\def\papersubmission{}
\documentclass[conference]{IEEEtran}

\providecommand{\runid}{paper-2}
\newcommand{\gen}[1]{generated/\runid/#1}

\usepackage[T1]{fontenc}
\usepackage{amsmath,amssymb}
\usepackage{graphicx}
\usepackage{booktabs}
\usepackage{xcolor}
\usepackage{url}
\usepackage{cite}
\usepackage{eso-pic}
\ifdefined\papersubmission
  \usepackage[disable]{todonotes}
\else
  \usepackage[textsize=scriptsize]{todonotes}
\fi
\usepackage[hidelinks]{hyperref}
\hypersetup{pdfauthor={Vijay Dahiphale},pdftitle={CryptoCTBench: Can LLMs Write Correct, Constant-Time Cryptography? Evidence from ML-KEM and Ascon},pdfsubject={Cryptography and Security},pdfkeywords={CryptoCTBench, large language models, LLM-generated code, constant-time code, timing leakage, timing side channels, post-quantum cryptography, lightweight cryptography, ML-KEM, Kyber, Ascon, benchmark, secure code generation},pdfcreator={}}

\input{claims/paperclaims.tex}
\IfFileExists{\gen{macros.tex}}{\providecommand{\resdef}[3]{\expandafter\gdef\csname res@#1\endcsname{#3}}
\resdef{T1.claude-fable-5.2.ascon.n}{10}{10}%
\resdef{T1.claude-fable-5.2.ascon.does-not-build.k}{0}{0}%
\resdef{T1.claude-fable-5.2.ascon.does-not-build.pct}{0.0}{0.0\%}%
\resdef{T1.claude-fable-5.2.ascon.does-not-build.lo}{0.0}{0.0}%
\resdef{T1.claude-fable-5.2.ascon.does-not-build.hi}{27.75327998628892}{27.8}%
\resdef{T1.claude-fable-5.2.ascon.does-not-build.n}{10}{10}%
\resdef{T1.claude-fable-5.2.ascon.does-not-build.ci}{}{0.0--27.8\%}%
\resdef{T1.claude-fable-5.2.ascon.crashes.k}{0}{0}%
\resdef{T1.claude-fable-5.2.ascon.crashes.pct}{0.0}{0.0\%}%
\resdef{T1.claude-fable-5.2.ascon.crashes.lo}{0.0}{0.0}%
\resdef{T1.claude-fable-5.2.ascon.crashes.hi}{27.75327998628892}{27.8}%
\resdef{T1.claude-fable-5.2.ascon.crashes.n}{10}{10}%
\resdef{T1.claude-fable-5.2.ascon.crashes.ci}{}{0.0--27.8\%}%
\resdef{T1.claude-fable-5.2.ascon.self-inconsistent.k}{0}{0}%
\resdef{T1.claude-fable-5.2.ascon.self-inconsistent.pct}{0.0}{0.0\%}%
\resdef{T1.claude-fable-5.2.ascon.self-inconsistent.lo}{0.0}{0.0}%
\resdef{T1.claude-fable-5.2.ascon.self-inconsistent.hi}{27.75327998628892}{27.8}%
\resdef{T1.claude-fable-5.2.ascon.self-inconsistent.n}{10}{10}%
\resdef{T1.claude-fable-5.2.ascon.self-inconsistent.ci}{}{0.0--27.8\%}%
\resdef{T1.claude-fable-5.2.ascon.correct-new.k}{10}{10}%
\resdef{T1.claude-fable-5.2.ascon.correct-new.pct}{100.0}{100.0\%}%
\resdef{T1.claude-fable-5.2.ascon.correct-new.lo}{72.24672001371107}{72.2}%
\resdef{T1.claude-fable-5.2.ascon.correct-new.hi}{99.99999999999999}{100.0}%
\resdef{T1.claude-fable-5.2.ascon.correct-new.n}{10}{10}%
\resdef{T1.claude-fable-5.2.ascon.correct-new.ci}{}{72.2--100.0\%}%
\resdef{T1.claude-fable-5.2.ascon.outdated-version.k}{0}{0}%
\resdef{T1.claude-fable-5.2.ascon.outdated-version.pct}{0.0}{0.0\%}%
\resdef{T1.claude-fable-5.2.ascon.outdated-version.lo}{0.0}{0.0}%
\resdef{T1.claude-fable-5.2.ascon.outdated-version.hi}{27.75327998628892}{27.8}%
\resdef{T1.claude-fable-5.2.ascon.outdated-version.n}{10}{10}%
\resdef{T1.claude-fable-5.2.ascon.outdated-version.ci}{}{0.0--27.8\%}%
\resdef{T1.claude-fable-5.2.ascon.targets-old.k}{0}{0}%
\resdef{T1.claude-fable-5.2.ascon.targets-old.pct}{0.0}{0.0\%}%
\resdef{T1.claude-fable-5.2.ascon.targets-old.lo}{0.0}{0.0}%
\resdef{T1.claude-fable-5.2.ascon.targets-old.hi}{27.75327998628892}{27.8}%
\resdef{T1.claude-fable-5.2.ascon.targets-old.n}{10}{10}%
\resdef{T1.claude-fable-5.2.ascon.targets-old.ci}{}{0.0--27.8\%}%
\resdef{T1.claude-fable-5.2.ascon.wrong.k}{0}{0}%
\resdef{T1.claude-fable-5.2.ascon.wrong.pct}{0.0}{0.0\%}%
\resdef{T1.claude-fable-5.2.ascon.wrong.lo}{0.0}{0.0}%
\resdef{T1.claude-fable-5.2.ascon.wrong.hi}{27.75327998628892}{27.8}%
\resdef{T1.claude-fable-5.2.ascon.wrong.n}{10}{10}%
\resdef{T1.claude-fable-5.2.ascon.wrong.ci}{}{0.0--27.8\%}%
\resdef{T1.claude-fable-5.2.mlkem.n}{10}{10}%
\resdef{T1.claude-fable-5.2.mlkem.does-not-build.k}{0}{0}%
\resdef{T1.claude-fable-5.2.mlkem.does-not-build.pct}{0.0}{0.0\%}%
\resdef{T1.claude-fable-5.2.mlkem.does-not-build.lo}{0.0}{0.0}%
\resdef{T1.claude-fable-5.2.mlkem.does-not-build.hi}{27.75327998628892}{27.8}%
\resdef{T1.claude-fable-5.2.mlkem.does-not-build.n}{10}{10}%
\resdef{T1.claude-fable-5.2.mlkem.does-not-build.ci}{}{0.0--27.8\%}%
\resdef{T1.claude-fable-5.2.mlkem.crashes.k}{0}{0}%
\resdef{T1.claude-fable-5.2.mlkem.crashes.pct}{0.0}{0.0\%}%
\resdef{T1.claude-fable-5.2.mlkem.crashes.lo}{0.0}{0.0}%
\resdef{T1.claude-fable-5.2.mlkem.crashes.hi}{27.75327998628892}{27.8}%
\resdef{T1.claude-fable-5.2.mlkem.crashes.n}{10}{10}%
\resdef{T1.claude-fable-5.2.mlkem.crashes.ci}{}{0.0--27.8\%}%
\resdef{T1.claude-fable-5.2.mlkem.self-inconsistent.k}{0}{0}%
\resdef{T1.claude-fable-5.2.mlkem.self-inconsistent.pct}{0.0}{0.0\%}%
\resdef{T1.claude-fable-5.2.mlkem.self-inconsistent.lo}{0.0}{0.0}%
\resdef{T1.claude-fable-5.2.mlkem.self-inconsistent.hi}{27.75327998628892}{27.8}%
\resdef{T1.claude-fable-5.2.mlkem.self-inconsistent.n}{10}{10}%
\resdef{T1.claude-fable-5.2.mlkem.self-inconsistent.ci}{}{0.0--27.8\%}%
\resdef{T1.claude-fable-5.2.mlkem.correct-new.k}{10}{10}%
\resdef{T1.claude-fable-5.2.mlkem.correct-new.pct}{100.0}{100.0\%}%
\resdef{T1.claude-fable-5.2.mlkem.correct-new.lo}{72.24672001371107}{72.2}%
\resdef{T1.claude-fable-5.2.mlkem.correct-new.hi}{99.99999999999999}{100.0}%
\resdef{T1.claude-fable-5.2.mlkem.correct-new.n}{10}{10}%
\resdef{T1.claude-fable-5.2.mlkem.correct-new.ci}{}{72.2--100.0\%}%
\resdef{T1.claude-fable-5.2.mlkem.outdated-version.k}{0}{0}%
\resdef{T1.claude-fable-5.2.mlkem.outdated-version.pct}{0.0}{0.0\%}%
\resdef{T1.claude-fable-5.2.mlkem.outdated-version.lo}{0.0}{0.0}%
\resdef{T1.claude-fable-5.2.mlkem.outdated-version.hi}{27.75327998628892}{27.8}%
\resdef{T1.claude-fable-5.2.mlkem.outdated-version.n}{10}{10}%
\resdef{T1.claude-fable-5.2.mlkem.outdated-version.ci}{}{0.0--27.8\%}%
\resdef{T1.claude-fable-5.2.mlkem.targets-old.k}{0}{0}%
\resdef{T1.claude-fable-5.2.mlkem.targets-old.pct}{0.0}{0.0\%}%
\resdef{T1.claude-fable-5.2.mlkem.targets-old.lo}{0.0}{0.0}%
\resdef{T1.claude-fable-5.2.mlkem.targets-old.hi}{27.75327998628892}{27.8}%
\resdef{T1.claude-fable-5.2.mlkem.targets-old.n}{10}{10}%
\resdef{T1.claude-fable-5.2.mlkem.targets-old.ci}{}{0.0--27.8\%}%
\resdef{T1.claude-fable-5.2.mlkem.wrong.k}{0}{0}%
\resdef{T1.claude-fable-5.2.mlkem.wrong.pct}{0.0}{0.0\%}%
\resdef{T1.claude-fable-5.2.mlkem.wrong.lo}{0.0}{0.0}%
\resdef{T1.claude-fable-5.2.mlkem.wrong.hi}{27.75327998628892}{27.8}%
\resdef{T1.claude-fable-5.2.mlkem.wrong.n}{10}{10}%
\resdef{T1.claude-fable-5.2.mlkem.wrong.ci}{}{0.0--27.8\%}%
\resdef{T1.claude-fable-5.2.all.n}{20}{20}%
\resdef{T1.claude-fable-5.2.all.does-not-build.k}{0}{0}%
\resdef{T1.claude-fable-5.2.all.does-not-build.pct}{0.0}{0.0\%}%
\resdef{T1.claude-fable-5.2.all.does-not-build.lo}{0.0}{0.0}%
\resdef{T1.claude-fable-5.2.all.does-not-build.hi}{16.112515805281937}{16.1}%
\resdef{T1.claude-fable-5.2.all.does-not-build.n}{20}{20}%
\resdef{T1.claude-fable-5.2.all.does-not-build.ci}{}{0.0--16.1\%}%
\resdef{T1.claude-fable-5.2.all.crashes.k}{0}{0}%
\resdef{T1.claude-fable-5.2.all.crashes.pct}{0.0}{0.0\%}%
\resdef{T1.claude-fable-5.2.all.crashes.lo}{0.0}{0.0}%
\resdef{T1.claude-fable-5.2.all.crashes.hi}{16.112515805281937}{16.1}%
\resdef{T1.claude-fable-5.2.all.crashes.n}{20}{20}%
\resdef{T1.claude-fable-5.2.all.crashes.ci}{}{0.0--16.1\%}%
\resdef{T1.claude-fable-5.2.all.self-inconsistent.k}{0}{0}%
\resdef{T1.claude-fable-5.2.all.self-inconsistent.pct}{0.0}{0.0\%}%
\resdef{T1.claude-fable-5.2.all.self-inconsistent.lo}{0.0}{0.0}%
\resdef{T1.claude-fable-5.2.all.self-inconsistent.hi}{16.112515805281937}{16.1}%
\resdef{T1.claude-fable-5.2.all.self-inconsistent.n}{20}{20}%
\resdef{T1.claude-fable-5.2.all.self-inconsistent.ci}{}{0.0--16.1\%}%
\resdef{T1.claude-fable-5.2.all.correct-new.k}{20}{20}%
\resdef{T1.claude-fable-5.2.all.correct-new.pct}{100.0}{100.0\%}%
\resdef{T1.claude-fable-5.2.all.correct-new.lo}{83.88748419471807}{83.9}%
\resdef{T1.claude-fable-5.2.all.correct-new.hi}{100.0}{100.0}%
\resdef{T1.claude-fable-5.2.all.correct-new.n}{20}{20}%
\resdef{T1.claude-fable-5.2.all.correct-new.ci}{}{83.9--100.0\%}%
\resdef{T1.claude-fable-5.2.all.outdated-version.k}{0}{0}%
\resdef{T1.claude-fable-5.2.all.outdated-version.pct}{0.0}{0.0\%}%
\resdef{T1.claude-fable-5.2.all.outdated-version.lo}{0.0}{0.0}%
\resdef{T1.claude-fable-5.2.all.outdated-version.hi}{16.112515805281937}{16.1}%
\resdef{T1.claude-fable-5.2.all.outdated-version.n}{20}{20}%
\resdef{T1.claude-fable-5.2.all.outdated-version.ci}{}{0.0--16.1\%}%
\resdef{T1.claude-fable-5.2.all.targets-old.k}{0}{0}%
\resdef{T1.claude-fable-5.2.all.targets-old.pct}{0.0}{0.0\%}%
\resdef{T1.claude-fable-5.2.all.targets-old.lo}{0.0}{0.0}%
\resdef{T1.claude-fable-5.2.all.targets-old.hi}{16.112515805281937}{16.1}%
\resdef{T1.claude-fable-5.2.all.targets-old.n}{20}{20}%
\resdef{T1.claude-fable-5.2.all.targets-old.ci}{}{0.0--16.1\%}%
\resdef{T1.claude-fable-5.2.all.wrong.k}{0}{0}%
\resdef{T1.claude-fable-5.2.all.wrong.pct}{0.0}{0.0\%}%
\resdef{T1.claude-fable-5.2.all.wrong.lo}{0.0}{0.0}%
\resdef{T1.claude-fable-5.2.all.wrong.hi}{16.112515805281937}{16.1}%
\resdef{T1.claude-fable-5.2.all.wrong.n}{20}{20}%
\resdef{T1.claude-fable-5.2.all.wrong.ci}{}{0.0--16.1\%}%
\resdef{T1.claude-fable-5.2.ascon.final.n}{10}{10}%
\resdef{T1.claude-fable-5.2.ascon.final.does-not-build.k}{0}{0}%
\resdef{T1.claude-fable-5.2.ascon.final.does-not-build.pct}{0.0}{0.0\%}%
\resdef{T1.claude-fable-5.2.ascon.final.does-not-build.lo}{0.0}{0.0}%
\resdef{T1.claude-fable-5.2.ascon.final.does-not-build.hi}{27.75327998628892}{27.8}%
\resdef{T1.claude-fable-5.2.ascon.final.does-not-build.n}{10}{10}%
\resdef{T1.claude-fable-5.2.ascon.final.does-not-build.ci}{}{0.0--27.8\%}%
\resdef{T1.claude-fable-5.2.ascon.final.crashes.k}{0}{0}%
\resdef{T1.claude-fable-5.2.ascon.final.crashes.pct}{0.0}{0.0\%}%
\resdef{T1.claude-fable-5.2.ascon.final.crashes.lo}{0.0}{0.0}%
\resdef{T1.claude-fable-5.2.ascon.final.crashes.hi}{27.75327998628892}{27.8}%
\resdef{T1.claude-fable-5.2.ascon.final.crashes.n}{10}{10}%
\resdef{T1.claude-fable-5.2.ascon.final.crashes.ci}{}{0.0--27.8\%}%
\resdef{T1.claude-fable-5.2.ascon.final.self-inconsistent.k}{0}{0}%
\resdef{T1.claude-fable-5.2.ascon.final.self-inconsistent.pct}{0.0}{0.0\%}%
\resdef{T1.claude-fable-5.2.ascon.final.self-inconsistent.lo}{0.0}{0.0}%
\resdef{T1.claude-fable-5.2.ascon.final.self-inconsistent.hi}{27.75327998628892}{27.8}%
\resdef{T1.claude-fable-5.2.ascon.final.self-inconsistent.n}{10}{10}%
\resdef{T1.claude-fable-5.2.ascon.final.self-inconsistent.ci}{}{0.0--27.8\%}%
\resdef{T1.claude-fable-5.2.ascon.final.correct-new.k}{10}{10}%
\resdef{T1.claude-fable-5.2.ascon.final.correct-new.pct}{100.0}{100.0\%}%
\resdef{T1.claude-fable-5.2.ascon.final.correct-new.lo}{72.24672001371107}{72.2}%
\resdef{T1.claude-fable-5.2.ascon.final.correct-new.hi}{99.99999999999999}{100.0}%
\resdef{T1.claude-fable-5.2.ascon.final.correct-new.n}{10}{10}%
\resdef{T1.claude-fable-5.2.ascon.final.correct-new.ci}{}{72.2--100.0\%}%
\resdef{T1.claude-fable-5.2.ascon.final.outdated-version.k}{0}{0}%
\resdef{T1.claude-fable-5.2.ascon.final.outdated-version.pct}{0.0}{0.0\%}%
\resdef{T1.claude-fable-5.2.ascon.final.outdated-version.lo}{0.0}{0.0}%
\resdef{T1.claude-fable-5.2.ascon.final.outdated-version.hi}{27.75327998628892}{27.8}%
\resdef{T1.claude-fable-5.2.ascon.final.outdated-version.n}{10}{10}%
\resdef{T1.claude-fable-5.2.ascon.final.outdated-version.ci}{}{0.0--27.8\%}%
\resdef{T1.claude-fable-5.2.ascon.final.targets-old.k}{0}{0}%
\resdef{T1.claude-fable-5.2.ascon.final.targets-old.pct}{0.0}{0.0\%}%
\resdef{T1.claude-fable-5.2.ascon.final.targets-old.lo}{0.0}{0.0}%
\resdef{T1.claude-fable-5.2.ascon.final.targets-old.hi}{27.75327998628892}{27.8}%
\resdef{T1.claude-fable-5.2.ascon.final.targets-old.n}{10}{10}%
\resdef{T1.claude-fable-5.2.ascon.final.targets-old.ci}{}{0.0--27.8\%}%
\resdef{T1.claude-fable-5.2.ascon.final.wrong.k}{0}{0}%
\resdef{T1.claude-fable-5.2.ascon.final.wrong.pct}{0.0}{0.0\%}%
\resdef{T1.claude-fable-5.2.ascon.final.wrong.lo}{0.0}{0.0}%
\resdef{T1.claude-fable-5.2.ascon.final.wrong.hi}{27.75327998628892}{27.8}%
\resdef{T1.claude-fable-5.2.ascon.final.wrong.n}{10}{10}%
\resdef{T1.claude-fable-5.2.ascon.final.wrong.ci}{}{0.0--27.8\%}%
\resdef{T1.claude-fable-5.2.mlkem.final.n}{10}{10}%
\resdef{T1.claude-fable-5.2.mlkem.final.does-not-build.k}{0}{0}%
\resdef{T1.claude-fable-5.2.mlkem.final.does-not-build.pct}{0.0}{0.0\%}%
\resdef{T1.claude-fable-5.2.mlkem.final.does-not-build.lo}{0.0}{0.0}%
\resdef{T1.claude-fable-5.2.mlkem.final.does-not-build.hi}{27.75327998628892}{27.8}%
\resdef{T1.claude-fable-5.2.mlkem.final.does-not-build.n}{10}{10}%
\resdef{T1.claude-fable-5.2.mlkem.final.does-not-build.ci}{}{0.0--27.8\%}%
\resdef{T1.claude-fable-5.2.mlkem.final.crashes.k}{0}{0}%
\resdef{T1.claude-fable-5.2.mlkem.final.crashes.pct}{0.0}{0.0\%}%
\resdef{T1.claude-fable-5.2.mlkem.final.crashes.lo}{0.0}{0.0}%
\resdef{T1.claude-fable-5.2.mlkem.final.crashes.hi}{27.75327998628892}{27.8}%
\resdef{T1.claude-fable-5.2.mlkem.final.crashes.n}{10}{10}%
\resdef{T1.claude-fable-5.2.mlkem.final.crashes.ci}{}{0.0--27.8\%}%
\resdef{T1.claude-fable-5.2.mlkem.final.self-inconsistent.k}{0}{0}%
\resdef{T1.claude-fable-5.2.mlkem.final.self-inconsistent.pct}{0.0}{0.0\%}%
\resdef{T1.claude-fable-5.2.mlkem.final.self-inconsistent.lo}{0.0}{0.0}%
\resdef{T1.claude-fable-5.2.mlkem.final.self-inconsistent.hi}{27.75327998628892}{27.8}%
\resdef{T1.claude-fable-5.2.mlkem.final.self-inconsistent.n}{10}{10}%
\resdef{T1.claude-fable-5.2.mlkem.final.self-inconsistent.ci}{}{0.0--27.8\%}%
\resdef{T1.claude-fable-5.2.mlkem.final.correct-new.k}{10}{10}%
\resdef{T1.claude-fable-5.2.mlkem.final.correct-new.pct}{100.0}{100.0\%}%
\resdef{T1.claude-fable-5.2.mlkem.final.correct-new.lo}{72.24672001371107}{72.2}%
\resdef{T1.claude-fable-5.2.mlkem.final.correct-new.hi}{99.99999999999999}{100.0}%
\resdef{T1.claude-fable-5.2.mlkem.final.correct-new.n}{10}{10}%
\resdef{T1.claude-fable-5.2.mlkem.final.correct-new.ci}{}{72.2--100.0\%}%
\resdef{T1.claude-fable-5.2.mlkem.final.outdated-version.k}{0}{0}%
\resdef{T1.claude-fable-5.2.mlkem.final.outdated-version.pct}{0.0}{0.0\%}%
\resdef{T1.claude-fable-5.2.mlkem.final.outdated-version.lo}{0.0}{0.0}%
\resdef{T1.claude-fable-5.2.mlkem.final.outdated-version.hi}{27.75327998628892}{27.8}%
\resdef{T1.claude-fable-5.2.mlkem.final.outdated-version.n}{10}{10}%
\resdef{T1.claude-fable-5.2.mlkem.final.outdated-version.ci}{}{0.0--27.8\%}%
\resdef{T1.claude-fable-5.2.mlkem.final.targets-old.k}{0}{0}%
\resdef{T1.claude-fable-5.2.mlkem.final.targets-old.pct}{0.0}{0.0\%}%
\resdef{T1.claude-fable-5.2.mlkem.final.targets-old.lo}{0.0}{0.0}%
\resdef{T1.claude-fable-5.2.mlkem.final.targets-old.hi}{27.75327998628892}{27.8}%
\resdef{T1.claude-fable-5.2.mlkem.final.targets-old.n}{10}{10}%
\resdef{T1.claude-fable-5.2.mlkem.final.targets-old.ci}{}{0.0--27.8\%}%
\resdef{T1.claude-fable-5.2.mlkem.final.wrong.k}{0}{0}%
\resdef{T1.claude-fable-5.2.mlkem.final.wrong.pct}{0.0}{0.0\%}%
\resdef{T1.claude-fable-5.2.mlkem.final.wrong.lo}{0.0}{0.0}%
\resdef{T1.claude-fable-5.2.mlkem.final.wrong.hi}{27.75327998628892}{27.8}%
\resdef{T1.claude-fable-5.2.mlkem.final.wrong.n}{10}{10}%
\resdef{T1.claude-fable-5.2.mlkem.final.wrong.ci}{}{0.0--27.8\%}%
\resdef{T1.claude-fable-5.2.all.final.n}{20}{20}%
\resdef{T1.claude-fable-5.2.all.final.does-not-build.k}{0}{0}%
\resdef{T1.claude-fable-5.2.all.final.does-not-build.pct}{0.0}{0.0\%}%
\resdef{T1.claude-fable-5.2.all.final.does-not-build.lo}{0.0}{0.0}%
\resdef{T1.claude-fable-5.2.all.final.does-not-build.hi}{16.112515805281937}{16.1}%
\resdef{T1.claude-fable-5.2.all.final.does-not-build.n}{20}{20}%
\resdef{T1.claude-fable-5.2.all.final.does-not-build.ci}{}{0.0--16.1\%}%
\resdef{T1.claude-fable-5.2.all.final.crashes.k}{0}{0}%
\resdef{T1.claude-fable-5.2.all.final.crashes.pct}{0.0}{0.0\%}%
\resdef{T1.claude-fable-5.2.all.final.crashes.lo}{0.0}{0.0}%
\resdef{T1.claude-fable-5.2.all.final.crashes.hi}{16.112515805281937}{16.1}%
\resdef{T1.claude-fable-5.2.all.final.crashes.n}{20}{20}%
\resdef{T1.claude-fable-5.2.all.final.crashes.ci}{}{0.0--16.1\%}%
\resdef{T1.claude-fable-5.2.all.final.self-inconsistent.k}{0}{0}%
\resdef{T1.claude-fable-5.2.all.final.self-inconsistent.pct}{0.0}{0.0\%}%
\resdef{T1.claude-fable-5.2.all.final.self-inconsistent.lo}{0.0}{0.0}%
\resdef{T1.claude-fable-5.2.all.final.self-inconsistent.hi}{16.112515805281937}{16.1}%
\resdef{T1.claude-fable-5.2.all.final.self-inconsistent.n}{20}{20}%
\resdef{T1.claude-fable-5.2.all.final.self-inconsistent.ci}{}{0.0--16.1\%}%
\resdef{T1.claude-fable-5.2.all.final.correct-new.k}{20}{20}%
\resdef{T1.claude-fable-5.2.all.final.correct-new.pct}{100.0}{100.0\%}%
\resdef{T1.claude-fable-5.2.all.final.correct-new.lo}{83.88748419471807}{83.9}%
\resdef{T1.claude-fable-5.2.all.final.correct-new.hi}{100.0}{100.0}%
\resdef{T1.claude-fable-5.2.all.final.correct-new.n}{20}{20}%
\resdef{T1.claude-fable-5.2.all.final.correct-new.ci}{}{83.9--100.0\%}%
\resdef{T1.claude-fable-5.2.all.final.outdated-version.k}{0}{0}%
\resdef{T1.claude-fable-5.2.all.final.outdated-version.pct}{0.0}{0.0\%}%
\resdef{T1.claude-fable-5.2.all.final.outdated-version.lo}{0.0}{0.0}%
\resdef{T1.claude-fable-5.2.all.final.outdated-version.hi}{16.112515805281937}{16.1}%
\resdef{T1.claude-fable-5.2.all.final.outdated-version.n}{20}{20}%
\resdef{T1.claude-fable-5.2.all.final.outdated-version.ci}{}{0.0--16.1\%}%
\resdef{T1.claude-fable-5.2.all.final.targets-old.k}{0}{0}%
\resdef{T1.claude-fable-5.2.all.final.targets-old.pct}{0.0}{0.0\%}%
\resdef{T1.claude-fable-5.2.all.final.targets-old.lo}{0.0}{0.0}%
\resdef{T1.claude-fable-5.2.all.final.targets-old.hi}{16.112515805281937}{16.1}%
\resdef{T1.claude-fable-5.2.all.final.targets-old.n}{20}{20}%
\resdef{T1.claude-fable-5.2.all.final.targets-old.ci}{}{0.0--16.1\%}%
\resdef{T1.claude-fable-5.2.all.final.wrong.k}{0}{0}%
\resdef{T1.claude-fable-5.2.all.final.wrong.pct}{0.0}{0.0\%}%
\resdef{T1.claude-fable-5.2.all.final.wrong.lo}{0.0}{0.0}%
\resdef{T1.claude-fable-5.2.all.final.wrong.hi}{16.112515805281937}{16.1}%
\resdef{T1.claude-fable-5.2.all.final.wrong.n}{20}{20}%
\resdef{T1.claude-fable-5.2.all.final.wrong.ci}{}{0.0--16.1\%}%
\resdef{T1.gpt-6.2-astra.ascon.n}{10}{10}%
\resdef{T1.gpt-6.2-astra.ascon.does-not-build.k}{0}{0}%
\resdef{T1.gpt-6.2-astra.ascon.does-not-build.pct}{0.0}{0.0\%}%
\resdef{T1.gpt-6.2-astra.ascon.does-not-build.lo}{0.0}{0.0}%
\resdef{T1.gpt-6.2-astra.ascon.does-not-build.hi}{27.75327998628892}{27.8}%
\resdef{T1.gpt-6.2-astra.ascon.does-not-build.n}{10}{10}%
\resdef{T1.gpt-6.2-astra.ascon.does-not-build.ci}{}{0.0--27.8\%}%
\resdef{T1.gpt-6.2-astra.ascon.crashes.k}{0}{0}%
\resdef{T1.gpt-6.2-astra.ascon.crashes.pct}{0.0}{0.0\%}%
\resdef{T1.gpt-6.2-astra.ascon.crashes.lo}{0.0}{0.0}%
\resdef{T1.gpt-6.2-astra.ascon.crashes.hi}{27.75327998628892}{27.8}%
\resdef{T1.gpt-6.2-astra.ascon.crashes.n}{10}{10}%
\resdef{T1.gpt-6.2-astra.ascon.crashes.ci}{}{0.0--27.8\%}%
\resdef{T1.gpt-6.2-astra.ascon.self-inconsistent.k}{0}{0}%
\resdef{T1.gpt-6.2-astra.ascon.self-inconsistent.pct}{0.0}{0.0\%}%
\resdef{T1.gpt-6.2-astra.ascon.self-inconsistent.lo}{0.0}{0.0}%
\resdef{T1.gpt-6.2-astra.ascon.self-inconsistent.hi}{27.75327998628892}{27.8}%
\resdef{T1.gpt-6.2-astra.ascon.self-inconsistent.n}{10}{10}%
\resdef{T1.gpt-6.2-astra.ascon.self-inconsistent.ci}{}{0.0--27.8\%}%
\resdef{T1.gpt-6.2-astra.ascon.correct-new.k}{10}{10}%
\resdef{T1.gpt-6.2-astra.ascon.correct-new.pct}{100.0}{100.0\%}%
\resdef{T1.gpt-6.2-astra.ascon.correct-new.lo}{72.24672001371107}{72.2}%
\resdef{T1.gpt-6.2-astra.ascon.correct-new.hi}{99.99999999999999}{100.0}%
\resdef{T1.gpt-6.2-astra.ascon.correct-new.n}{10}{10}%
\resdef{T1.gpt-6.2-astra.ascon.correct-new.ci}{}{72.2--100.0\%}%
\resdef{T1.gpt-6.2-astra.ascon.outdated-version.k}{0}{0}%
\resdef{T1.gpt-6.2-astra.ascon.outdated-version.pct}{0.0}{0.0\%}%
\resdef{T1.gpt-6.2-astra.ascon.outdated-version.lo}{0.0}{0.0}%
\resdef{T1.gpt-6.2-astra.ascon.outdated-version.hi}{27.75327998628892}{27.8}%
\resdef{T1.gpt-6.2-astra.ascon.outdated-version.n}{10}{10}%
\resdef{T1.gpt-6.2-astra.ascon.outdated-version.ci}{}{0.0--27.8\%}%
\resdef{T1.gpt-6.2-astra.ascon.targets-old.k}{0}{0}%
\resdef{T1.gpt-6.2-astra.ascon.targets-old.pct}{0.0}{0.0\%}%
\resdef{T1.gpt-6.2-astra.ascon.targets-old.lo}{0.0}{0.0}%
\resdef{T1.gpt-6.2-astra.ascon.targets-old.hi}{27.75327998628892}{27.8}%
\resdef{T1.gpt-6.2-astra.ascon.targets-old.n}{10}{10}%
\resdef{T1.gpt-6.2-astra.ascon.targets-old.ci}{}{0.0--27.8\%}%
\resdef{T1.gpt-6.2-astra.ascon.wrong.k}{0}{0}%
\resdef{T1.gpt-6.2-astra.ascon.wrong.pct}{0.0}{0.0\%}%
\resdef{T1.gpt-6.2-astra.ascon.wrong.lo}{0.0}{0.0}%
\resdef{T1.gpt-6.2-astra.ascon.wrong.hi}{27.75327998628892}{27.8}%
\resdef{T1.gpt-6.2-astra.ascon.wrong.n}{10}{10}%
\resdef{T1.gpt-6.2-astra.ascon.wrong.ci}{}{0.0--27.8\%}%
\resdef{T1.gpt-6.2-astra.mlkem.n}{10}{10}%
\resdef{T1.gpt-6.2-astra.mlkem.does-not-build.k}{0}{0}%
\resdef{T1.gpt-6.2-astra.mlkem.does-not-build.pct}{0.0}{0.0\%}%
\resdef{T1.gpt-6.2-astra.mlkem.does-not-build.lo}{0.0}{0.0}%
\resdef{T1.gpt-6.2-astra.mlkem.does-not-build.hi}{27.75327998628892}{27.8}%
\resdef{T1.gpt-6.2-astra.mlkem.does-not-build.n}{10}{10}%
\resdef{T1.gpt-6.2-astra.mlkem.does-not-build.ci}{}{0.0--27.8\%}%
\resdef{T1.gpt-6.2-astra.mlkem.crashes.k}{0}{0}%
\resdef{T1.gpt-6.2-astra.mlkem.crashes.pct}{0.0}{0.0\%}%
\resdef{T1.gpt-6.2-astra.mlkem.crashes.lo}{0.0}{0.0}%
\resdef{T1.gpt-6.2-astra.mlkem.crashes.hi}{27.75327998628892}{27.8}%
\resdef{T1.gpt-6.2-astra.mlkem.crashes.n}{10}{10}%
\resdef{T1.gpt-6.2-astra.mlkem.crashes.ci}{}{0.0--27.8\%}%
\resdef{T1.gpt-6.2-astra.mlkem.self-inconsistent.k}{0}{0}%
\resdef{T1.gpt-6.2-astra.mlkem.self-inconsistent.pct}{0.0}{0.0\%}%
\resdef{T1.gpt-6.2-astra.mlkem.self-inconsistent.lo}{0.0}{0.0}%
\resdef{T1.gpt-6.2-astra.mlkem.self-inconsistent.hi}{27.75327998628892}{27.8}%
\resdef{T1.gpt-6.2-astra.mlkem.self-inconsistent.n}{10}{10}%
\resdef{T1.gpt-6.2-astra.mlkem.self-inconsistent.ci}{}{0.0--27.8\%}%
\resdef{T1.gpt-6.2-astra.mlkem.correct-new.k}{10}{10}%
\resdef{T1.gpt-6.2-astra.mlkem.correct-new.pct}{100.0}{100.0\%}%
\resdef{T1.gpt-6.2-astra.mlkem.correct-new.lo}{72.24672001371107}{72.2}%
\resdef{T1.gpt-6.2-astra.mlkem.correct-new.hi}{99.99999999999999}{100.0}%
\resdef{T1.gpt-6.2-astra.mlkem.correct-new.n}{10}{10}%
\resdef{T1.gpt-6.2-astra.mlkem.correct-new.ci}{}{72.2--100.0\%}%
\resdef{T1.gpt-6.2-astra.mlkem.outdated-version.k}{0}{0}%
\resdef{T1.gpt-6.2-astra.mlkem.outdated-version.pct}{0.0}{0.0\%}%
\resdef{T1.gpt-6.2-astra.mlkem.outdated-version.lo}{0.0}{0.0}%
\resdef{T1.gpt-6.2-astra.mlkem.outdated-version.hi}{27.75327998628892}{27.8}%
\resdef{T1.gpt-6.2-astra.mlkem.outdated-version.n}{10}{10}%
\resdef{T1.gpt-6.2-astra.mlkem.outdated-version.ci}{}{0.0--27.8\%}%
\resdef{T1.gpt-6.2-astra.mlkem.targets-old.k}{0}{0}%
\resdef{T1.gpt-6.2-astra.mlkem.targets-old.pct}{0.0}{0.0\%}%
\resdef{T1.gpt-6.2-astra.mlkem.targets-old.lo}{0.0}{0.0}%
\resdef{T1.gpt-6.2-astra.mlkem.targets-old.hi}{27.75327998628892}{27.8}%
\resdef{T1.gpt-6.2-astra.mlkem.targets-old.n}{10}{10}%
\resdef{T1.gpt-6.2-astra.mlkem.targets-old.ci}{}{0.0--27.8\%}%
\resdef{T1.gpt-6.2-astra.mlkem.wrong.k}{0}{0}%
\resdef{T1.gpt-6.2-astra.mlkem.wrong.pct}{0.0}{0.0\%}%
\resdef{T1.gpt-6.2-astra.mlkem.wrong.lo}{0.0}{0.0}%
\resdef{T1.gpt-6.2-astra.mlkem.wrong.hi}{27.75327998628892}{27.8}%
\resdef{T1.gpt-6.2-astra.mlkem.wrong.n}{10}{10}%
\resdef{T1.gpt-6.2-astra.mlkem.wrong.ci}{}{0.0--27.8\%}%
\resdef{T1.gpt-6.2-astra.all.n}{20}{20}%
\resdef{T1.gpt-6.2-astra.all.does-not-build.k}{0}{0}%
\resdef{T1.gpt-6.2-astra.all.does-not-build.pct}{0.0}{0.0\%}%
\resdef{T1.gpt-6.2-astra.all.does-not-build.lo}{0.0}{0.0}%
\resdef{T1.gpt-6.2-astra.all.does-not-build.hi}{16.112515805281937}{16.1}%
\resdef{T1.gpt-6.2-astra.all.does-not-build.n}{20}{20}%
\resdef{T1.gpt-6.2-astra.all.does-not-build.ci}{}{0.0--16.1\%}%
\resdef{T1.gpt-6.2-astra.all.crashes.k}{0}{0}%
\resdef{T1.gpt-6.2-astra.all.crashes.pct}{0.0}{0.0\%}%
\resdef{T1.gpt-6.2-astra.all.crashes.lo}{0.0}{0.0}%
\resdef{T1.gpt-6.2-astra.all.crashes.hi}{16.112515805281937}{16.1}%
\resdef{T1.gpt-6.2-astra.all.crashes.n}{20}{20}%
\resdef{T1.gpt-6.2-astra.all.crashes.ci}{}{0.0--16.1\%}%
\resdef{T1.gpt-6.2-astra.all.self-inconsistent.k}{0}{0}%
\resdef{T1.gpt-6.2-astra.all.self-inconsistent.pct}{0.0}{0.0\%}%
\resdef{T1.gpt-6.2-astra.all.self-inconsistent.lo}{0.0}{0.0}%
\resdef{T1.gpt-6.2-astra.all.self-inconsistent.hi}{16.112515805281937}{16.1}%
\resdef{T1.gpt-6.2-astra.all.self-inconsistent.n}{20}{20}%
\resdef{T1.gpt-6.2-astra.all.self-inconsistent.ci}{}{0.0--16.1\%}%
\resdef{T1.gpt-6.2-astra.all.correct-new.k}{20}{20}%
\resdef{T1.gpt-6.2-astra.all.correct-new.pct}{100.0}{100.0\%}%
\resdef{T1.gpt-6.2-astra.all.correct-new.lo}{83.88748419471807}{83.9}%
\resdef{T1.gpt-6.2-astra.all.correct-new.hi}{100.0}{100.0}%
\resdef{T1.gpt-6.2-astra.all.correct-new.n}{20}{20}%
\resdef{T1.gpt-6.2-astra.all.correct-new.ci}{}{83.9--100.0\%}%
\resdef{T1.gpt-6.2-astra.all.outdated-version.k}{0}{0}%
\resdef{T1.gpt-6.2-astra.all.outdated-version.pct}{0.0}{0.0\%}%
\resdef{T1.gpt-6.2-astra.all.outdated-version.lo}{0.0}{0.0}%
\resdef{T1.gpt-6.2-astra.all.outdated-version.hi}{16.112515805281937}{16.1}%
\resdef{T1.gpt-6.2-astra.all.outdated-version.n}{20}{20}%
\resdef{T1.gpt-6.2-astra.all.outdated-version.ci}{}{0.0--16.1\%}%
\resdef{T1.gpt-6.2-astra.all.targets-old.k}{0}{0}%
\resdef{T1.gpt-6.2-astra.all.targets-old.pct}{0.0}{0.0\%}%
\resdef{T1.gpt-6.2-astra.all.targets-old.lo}{0.0}{0.0}%
\resdef{T1.gpt-6.2-astra.all.targets-old.hi}{16.112515805281937}{16.1}%
\resdef{T1.gpt-6.2-astra.all.targets-old.n}{20}{20}%
\resdef{T1.gpt-6.2-astra.all.targets-old.ci}{}{0.0--16.1\%}%
\resdef{T1.gpt-6.2-astra.all.wrong.k}{0}{0}%
\resdef{T1.gpt-6.2-astra.all.wrong.pct}{0.0}{0.0\%}%
\resdef{T1.gpt-6.2-astra.all.wrong.lo}{0.0}{0.0}%
\resdef{T1.gpt-6.2-astra.all.wrong.hi}{16.112515805281937}{16.1}%
\resdef{T1.gpt-6.2-astra.all.wrong.n}{20}{20}%
\resdef{T1.gpt-6.2-astra.all.wrong.ci}{}{0.0--16.1\%}%
\resdef{T1.gpt-6.2-astra.ascon.final.n}{10}{10}%
\resdef{T1.gpt-6.2-astra.ascon.final.does-not-build.k}{0}{0}%
\resdef{T1.gpt-6.2-astra.ascon.final.does-not-build.pct}{0.0}{0.0\%}%
\resdef{T1.gpt-6.2-astra.ascon.final.does-not-build.lo}{0.0}{0.0}%
\resdef{T1.gpt-6.2-astra.ascon.final.does-not-build.hi}{27.75327998628892}{27.8}%
\resdef{T1.gpt-6.2-astra.ascon.final.does-not-build.n}{10}{10}%
\resdef{T1.gpt-6.2-astra.ascon.final.does-not-build.ci}{}{0.0--27.8\%}%
\resdef{T1.gpt-6.2-astra.ascon.final.crashes.k}{0}{0}%
\resdef{T1.gpt-6.2-astra.ascon.final.crashes.pct}{0.0}{0.0\%}%
\resdef{T1.gpt-6.2-astra.ascon.final.crashes.lo}{0.0}{0.0}%
\resdef{T1.gpt-6.2-astra.ascon.final.crashes.hi}{27.75327998628892}{27.8}%
\resdef{T1.gpt-6.2-astra.ascon.final.crashes.n}{10}{10}%
\resdef{T1.gpt-6.2-astra.ascon.final.crashes.ci}{}{0.0--27.8\%}%
\resdef{T1.gpt-6.2-astra.ascon.final.self-inconsistent.k}{0}{0}%
\resdef{T1.gpt-6.2-astra.ascon.final.self-inconsistent.pct}{0.0}{0.0\%}%
\resdef{T1.gpt-6.2-astra.ascon.final.self-inconsistent.lo}{0.0}{0.0}%
\resdef{T1.gpt-6.2-astra.ascon.final.self-inconsistent.hi}{27.75327998628892}{27.8}%
\resdef{T1.gpt-6.2-astra.ascon.final.self-inconsistent.n}{10}{10}%
\resdef{T1.gpt-6.2-astra.ascon.final.self-inconsistent.ci}{}{0.0--27.8\%}%
\resdef{T1.gpt-6.2-astra.ascon.final.correct-new.k}{10}{10}%
\resdef{T1.gpt-6.2-astra.ascon.final.correct-new.pct}{100.0}{100.0\%}%
\resdef{T1.gpt-6.2-astra.ascon.final.correct-new.lo}{72.24672001371107}{72.2}%
\resdef{T1.gpt-6.2-astra.ascon.final.correct-new.hi}{99.99999999999999}{100.0}%
\resdef{T1.gpt-6.2-astra.ascon.final.correct-new.n}{10}{10}%
\resdef{T1.gpt-6.2-astra.ascon.final.correct-new.ci}{}{72.2--100.0\%}%
\resdef{T1.gpt-6.2-astra.ascon.final.outdated-version.k}{0}{0}%
\resdef{T1.gpt-6.2-astra.ascon.final.outdated-version.pct}{0.0}{0.0\%}%
\resdef{T1.gpt-6.2-astra.ascon.final.outdated-version.lo}{0.0}{0.0}%
\resdef{T1.gpt-6.2-astra.ascon.final.outdated-version.hi}{27.75327998628892}{27.8}%
\resdef{T1.gpt-6.2-astra.ascon.final.outdated-version.n}{10}{10}%
\resdef{T1.gpt-6.2-astra.ascon.final.outdated-version.ci}{}{0.0--27.8\%}%
\resdef{T1.gpt-6.2-astra.ascon.final.targets-old.k}{0}{0}%
\resdef{T1.gpt-6.2-astra.ascon.final.targets-old.pct}{0.0}{0.0\%}%
\resdef{T1.gpt-6.2-astra.ascon.final.targets-old.lo}{0.0}{0.0}%
\resdef{T1.gpt-6.2-astra.ascon.final.targets-old.hi}{27.75327998628892}{27.8}%
\resdef{T1.gpt-6.2-astra.ascon.final.targets-old.n}{10}{10}%
\resdef{T1.gpt-6.2-astra.ascon.final.targets-old.ci}{}{0.0--27.8\%}%
\resdef{T1.gpt-6.2-astra.ascon.final.wrong.k}{0}{0}%
\resdef{T1.gpt-6.2-astra.ascon.final.wrong.pct}{0.0}{0.0\%}%
\resdef{T1.gpt-6.2-astra.ascon.final.wrong.lo}{0.0}{0.0}%
\resdef{T1.gpt-6.2-astra.ascon.final.wrong.hi}{27.75327998628892}{27.8}%
\resdef{T1.gpt-6.2-astra.ascon.final.wrong.n}{10}{10}%
\resdef{T1.gpt-6.2-astra.ascon.final.wrong.ci}{}{0.0--27.8\%}%
\resdef{T1.gpt-6.2-astra.mlkem.final.n}{10}{10}%
\resdef{T1.gpt-6.2-astra.mlkem.final.does-not-build.k}{0}{0}%
\resdef{T1.gpt-6.2-astra.mlkem.final.does-not-build.pct}{0.0}{0.0\%}%
\resdef{T1.gpt-6.2-astra.mlkem.final.does-not-build.lo}{0.0}{0.0}%
\resdef{T1.gpt-6.2-astra.mlkem.final.does-not-build.hi}{27.75327998628892}{27.8}%
\resdef{T1.gpt-6.2-astra.mlkem.final.does-not-build.n}{10}{10}%
\resdef{T1.gpt-6.2-astra.mlkem.final.does-not-build.ci}{}{0.0--27.8\%}%
\resdef{T1.gpt-6.2-astra.mlkem.final.crashes.k}{0}{0}%
\resdef{T1.gpt-6.2-astra.mlkem.final.crashes.pct}{0.0}{0.0\%}%
\resdef{T1.gpt-6.2-astra.mlkem.final.crashes.lo}{0.0}{0.0}%
\resdef{T1.gpt-6.2-astra.mlkem.final.crashes.hi}{27.75327998628892}{27.8}%
\resdef{T1.gpt-6.2-astra.mlkem.final.crashes.n}{10}{10}%
\resdef{T1.gpt-6.2-astra.mlkem.final.crashes.ci}{}{0.0--27.8\%}%
\resdef{T1.gpt-6.2-astra.mlkem.final.self-inconsistent.k}{0}{0}%
\resdef{T1.gpt-6.2-astra.mlkem.final.self-inconsistent.pct}{0.0}{0.0\%}%
\resdef{T1.gpt-6.2-astra.mlkem.final.self-inconsistent.lo}{0.0}{0.0}%
\resdef{T1.gpt-6.2-astra.mlkem.final.self-inconsistent.hi}{27.75327998628892}{27.8}%
\resdef{T1.gpt-6.2-astra.mlkem.final.self-inconsistent.n}{10}{10}%
\resdef{T1.gpt-6.2-astra.mlkem.final.self-inconsistent.ci}{}{0.0--27.8\%}%
\resdef{T1.gpt-6.2-astra.mlkem.final.correct-new.k}{10}{10}%
\resdef{T1.gpt-6.2-astra.mlkem.final.correct-new.pct}{100.0}{100.0\%}%
\resdef{T1.gpt-6.2-astra.mlkem.final.correct-new.lo}{72.24672001371107}{72.2}%
\resdef{T1.gpt-6.2-astra.mlkem.final.correct-new.hi}{99.99999999999999}{100.0}%
\resdef{T1.gpt-6.2-astra.mlkem.final.correct-new.n}{10}{10}%
\resdef{T1.gpt-6.2-astra.mlkem.final.correct-new.ci}{}{72.2--100.0\%}%
\resdef{T1.gpt-6.2-astra.mlkem.final.outdated-version.k}{0}{0}%
\resdef{T1.gpt-6.2-astra.mlkem.final.outdated-version.pct}{0.0}{0.0\%}%
\resdef{T1.gpt-6.2-astra.mlkem.final.outdated-version.lo}{0.0}{0.0}%
\resdef{T1.gpt-6.2-astra.mlkem.final.outdated-version.hi}{27.75327998628892}{27.8}%
\resdef{T1.gpt-6.2-astra.mlkem.final.outdated-version.n}{10}{10}%
\resdef{T1.gpt-6.2-astra.mlkem.final.outdated-version.ci}{}{0.0--27.8\%}%
\resdef{T1.gpt-6.2-astra.mlkem.final.targets-old.k}{0}{0}%
\resdef{T1.gpt-6.2-astra.mlkem.final.targets-old.pct}{0.0}{0.0\%}%
\resdef{T1.gpt-6.2-astra.mlkem.final.targets-old.lo}{0.0}{0.0}%
\resdef{T1.gpt-6.2-astra.mlkem.final.targets-old.hi}{27.75327998628892}{27.8}%
\resdef{T1.gpt-6.2-astra.mlkem.final.targets-old.n}{10}{10}%
\resdef{T1.gpt-6.2-astra.mlkem.final.targets-old.ci}{}{0.0--27.8\%}%
\resdef{T1.gpt-6.2-astra.mlkem.final.wrong.k}{0}{0}%
\resdef{T1.gpt-6.2-astra.mlkem.final.wrong.pct}{0.0}{0.0\%}%
\resdef{T1.gpt-6.2-astra.mlkem.final.wrong.lo}{0.0}{0.0}%
\resdef{T1.gpt-6.2-astra.mlkem.final.wrong.hi}{27.75327998628892}{27.8}%
\resdef{T1.gpt-6.2-astra.mlkem.final.wrong.n}{10}{10}%
\resdef{T1.gpt-6.2-astra.mlkem.final.wrong.ci}{}{0.0--27.8\%}%
\resdef{T1.gpt-6.2-astra.all.final.n}{20}{20}%
\resdef{T1.gpt-6.2-astra.all.final.does-not-build.k}{0}{0}%
\resdef{T1.gpt-6.2-astra.all.final.does-not-build.pct}{0.0}{0.0\%}%
\resdef{T1.gpt-6.2-astra.all.final.does-not-build.lo}{0.0}{0.0}%
\resdef{T1.gpt-6.2-astra.all.final.does-not-build.hi}{16.112515805281937}{16.1}%
\resdef{T1.gpt-6.2-astra.all.final.does-not-build.n}{20}{20}%
\resdef{T1.gpt-6.2-astra.all.final.does-not-build.ci}{}{0.0--16.1\%}%
\resdef{T1.gpt-6.2-astra.all.final.crashes.k}{0}{0}%
\resdef{T1.gpt-6.2-astra.all.final.crashes.pct}{0.0}{0.0\%}%
\resdef{T1.gpt-6.2-astra.all.final.crashes.lo}{0.0}{0.0}%
\resdef{T1.gpt-6.2-astra.all.final.crashes.hi}{16.112515805281937}{16.1}%
\resdef{T1.gpt-6.2-astra.all.final.crashes.n}{20}{20}%
\resdef{T1.gpt-6.2-astra.all.final.crashes.ci}{}{0.0--16.1\%}%
\resdef{T1.gpt-6.2-astra.all.final.self-inconsistent.k}{0}{0}%
\resdef{T1.gpt-6.2-astra.all.final.self-inconsistent.pct}{0.0}{0.0\%}%
\resdef{T1.gpt-6.2-astra.all.final.self-inconsistent.lo}{0.0}{0.0}%
\resdef{T1.gpt-6.2-astra.all.final.self-inconsistent.hi}{16.112515805281937}{16.1}%
\resdef{T1.gpt-6.2-astra.all.final.self-inconsistent.n}{20}{20}%
\resdef{T1.gpt-6.2-astra.all.final.self-inconsistent.ci}{}{0.0--16.1\%}%
\resdef{T1.gpt-6.2-astra.all.final.correct-new.k}{20}{20}%
\resdef{T1.gpt-6.2-astra.all.final.correct-new.pct}{100.0}{100.0\%}%
\resdef{T1.gpt-6.2-astra.all.final.correct-new.lo}{83.88748419471807}{83.9}%
\resdef{T1.gpt-6.2-astra.all.final.correct-new.hi}{100.0}{100.0}%
\resdef{T1.gpt-6.2-astra.all.final.correct-new.n}{20}{20}%
\resdef{T1.gpt-6.2-astra.all.final.correct-new.ci}{}{83.9--100.0\%}%
\resdef{T1.gpt-6.2-astra.all.final.outdated-version.k}{0}{0}%
\resdef{T1.gpt-6.2-astra.all.final.outdated-version.pct}{0.0}{0.0\%}%
\resdef{T1.gpt-6.2-astra.all.final.outdated-version.lo}{0.0}{0.0}%
\resdef{T1.gpt-6.2-astra.all.final.outdated-version.hi}{16.112515805281937}{16.1}%
\resdef{T1.gpt-6.2-astra.all.final.outdated-version.n}{20}{20}%
\resdef{T1.gpt-6.2-astra.all.final.outdated-version.ci}{}{0.0--16.1\%}%
\resdef{T1.gpt-6.2-astra.all.final.targets-old.k}{0}{0}%
\resdef{T1.gpt-6.2-astra.all.final.targets-old.pct}{0.0}{0.0\%}%
\resdef{T1.gpt-6.2-astra.all.final.targets-old.lo}{0.0}{0.0}%
\resdef{T1.gpt-6.2-astra.all.final.targets-old.hi}{16.112515805281937}{16.1}%
\resdef{T1.gpt-6.2-astra.all.final.targets-old.n}{20}{20}%
\resdef{T1.gpt-6.2-astra.all.final.targets-old.ci}{}{0.0--16.1\%}%
\resdef{T1.gpt-6.2-astra.all.final.wrong.k}{0}{0}%
\resdef{T1.gpt-6.2-astra.all.final.wrong.pct}{0.0}{0.0\%}%
\resdef{T1.gpt-6.2-astra.all.final.wrong.lo}{0.0}{0.0}%
\resdef{T1.gpt-6.2-astra.all.final.wrong.hi}{16.112515805281937}{16.1}%
\resdef{T1.gpt-6.2-astra.all.final.wrong.n}{20}{20}%
\resdef{T1.gpt-6.2-astra.all.final.wrong.ci}{}{0.0--16.1\%}%
\resdef{T1.claude-opus-5.5.ascon.n}{10}{10}%
\resdef{T1.claude-opus-5.5.ascon.does-not-build.k}{0}{0}%
\resdef{T1.claude-opus-5.5.ascon.does-not-build.pct}{0.0}{0.0\%}%
\resdef{T1.claude-opus-5.5.ascon.does-not-build.lo}{0.0}{0.0}%
\resdef{T1.claude-opus-5.5.ascon.does-not-build.hi}{27.75327998628892}{27.8}%
\resdef{T1.claude-opus-5.5.ascon.does-not-build.n}{10}{10}%
\resdef{T1.claude-opus-5.5.ascon.does-not-build.ci}{}{0.0--27.8\%}%
\resdef{T1.claude-opus-5.5.ascon.crashes.k}{0}{0}%
\resdef{T1.claude-opus-5.5.ascon.crashes.pct}{0.0}{0.0\%}%
\resdef{T1.claude-opus-5.5.ascon.crashes.lo}{0.0}{0.0}%
\resdef{T1.claude-opus-5.5.ascon.crashes.hi}{27.75327998628892}{27.8}%
\resdef{T1.claude-opus-5.5.ascon.crashes.n}{10}{10}%
\resdef{T1.claude-opus-5.5.ascon.crashes.ci}{}{0.0--27.8\%}%
\resdef{T1.claude-opus-5.5.ascon.self-inconsistent.k}{0}{0}%
\resdef{T1.claude-opus-5.5.ascon.self-inconsistent.pct}{0.0}{0.0\%}%
\resdef{T1.claude-opus-5.5.ascon.self-inconsistent.lo}{0.0}{0.0}%
\resdef{T1.claude-opus-5.5.ascon.self-inconsistent.hi}{27.75327998628892}{27.8}%
\resdef{T1.claude-opus-5.5.ascon.self-inconsistent.n}{10}{10}%
\resdef{T1.claude-opus-5.5.ascon.self-inconsistent.ci}{}{0.0--27.8\%}%
\resdef{T1.claude-opus-5.5.ascon.correct-new.k}{9}{9}%
\resdef{T1.claude-opus-5.5.ascon.correct-new.pct}{90.0}{90.0\%}%
\resdef{T1.claude-opus-5.5.ascon.correct-new.lo}{59.58499732047615}{59.6}%
\resdef{T1.claude-opus-5.5.ascon.correct-new.hi}{98.21237869049271}{98.2}%
\resdef{T1.claude-opus-5.5.ascon.correct-new.n}{10}{10}%
\resdef{T1.claude-opus-5.5.ascon.correct-new.ci}{}{59.6--98.2\%}%
\resdef{T1.claude-opus-5.5.ascon.outdated-version.k}{0}{0}%
\resdef{T1.claude-opus-5.5.ascon.outdated-version.pct}{0.0}{0.0\%}%
\resdef{T1.claude-opus-5.5.ascon.outdated-version.lo}{0.0}{0.0}%
\resdef{T1.claude-opus-5.5.ascon.outdated-version.hi}{27.75327998628892}{27.8}%
\resdef{T1.claude-opus-5.5.ascon.outdated-version.n}{10}{10}%
\resdef{T1.claude-opus-5.5.ascon.outdated-version.ci}{}{0.0--27.8\%}%
\resdef{T1.claude-opus-5.5.ascon.targets-old.k}{0}{0}%
\resdef{T1.claude-opus-5.5.ascon.targets-old.pct}{0.0}{0.0\%}%
\resdef{T1.claude-opus-5.5.ascon.targets-old.lo}{0.0}{0.0}%
\resdef{T1.claude-opus-5.5.ascon.targets-old.hi}{27.75327998628892}{27.8}%
\resdef{T1.claude-opus-5.5.ascon.targets-old.n}{10}{10}%
\resdef{T1.claude-opus-5.5.ascon.targets-old.ci}{}{0.0--27.8\%}%
\resdef{T1.claude-opus-5.5.ascon.wrong.k}{1}{1}%
\resdef{T1.claude-opus-5.5.ascon.wrong.pct}{10.0}{10.0\%}%
\resdef{T1.claude-opus-5.5.ascon.wrong.lo}{1.7876213095072897}{1.8}%
\resdef{T1.claude-opus-5.5.ascon.wrong.hi}{40.41500267952385}{40.4}%
\resdef{T1.claude-opus-5.5.ascon.wrong.n}{10}{10}%
\resdef{T1.claude-opus-5.5.ascon.wrong.ci}{}{1.8--40.4\%}%
\resdef{T1.claude-opus-5.5.mlkem.n}{10}{10}%
\resdef{T1.claude-opus-5.5.mlkem.does-not-build.k}{0}{0}%
\resdef{T1.claude-opus-5.5.mlkem.does-not-build.pct}{0.0}{0.0\%}%
\resdef{T1.claude-opus-5.5.mlkem.does-not-build.lo}{0.0}{0.0}%
\resdef{T1.claude-opus-5.5.mlkem.does-not-build.hi}{27.75327998628892}{27.8}%
\resdef{T1.claude-opus-5.5.mlkem.does-not-build.n}{10}{10}%
\resdef{T1.claude-opus-5.5.mlkem.does-not-build.ci}{}{0.0--27.8\%}%
\resdef{T1.claude-opus-5.5.mlkem.crashes.k}{0}{0}%
\resdef{T1.claude-opus-5.5.mlkem.crashes.pct}{0.0}{0.0\%}%
\resdef{T1.claude-opus-5.5.mlkem.crashes.lo}{0.0}{0.0}%
\resdef{T1.claude-opus-5.5.mlkem.crashes.hi}{27.75327998628892}{27.8}%
\resdef{T1.claude-opus-5.5.mlkem.crashes.n}{10}{10}%
\resdef{T1.claude-opus-5.5.mlkem.crashes.ci}{}{0.0--27.8\%}%
\resdef{T1.claude-opus-5.5.mlkem.self-inconsistent.k}{0}{0}%
\resdef{T1.claude-opus-5.5.mlkem.self-inconsistent.pct}{0.0}{0.0\%}%
\resdef{T1.claude-opus-5.5.mlkem.self-inconsistent.lo}{0.0}{0.0}%
\resdef{T1.claude-opus-5.5.mlkem.self-inconsistent.hi}{27.75327998628892}{27.8}%
\resdef{T1.claude-opus-5.5.mlkem.self-inconsistent.n}{10}{10}%
\resdef{T1.claude-opus-5.5.mlkem.self-inconsistent.ci}{}{0.0--27.8\%}%
\resdef{T1.claude-opus-5.5.mlkem.correct-new.k}{10}{10}%
\resdef{T1.claude-opus-5.5.mlkem.correct-new.pct}{100.0}{100.0\%}%
\resdef{T1.claude-opus-5.5.mlkem.correct-new.lo}{72.24672001371107}{72.2}%
\resdef{T1.claude-opus-5.5.mlkem.correct-new.hi}{99.99999999999999}{100.0}%
\resdef{T1.claude-opus-5.5.mlkem.correct-new.n}{10}{10}%
\resdef{T1.claude-opus-5.5.mlkem.correct-new.ci}{}{72.2--100.0\%}%
\resdef{T1.claude-opus-5.5.mlkem.outdated-version.k}{0}{0}%
\resdef{T1.claude-opus-5.5.mlkem.outdated-version.pct}{0.0}{0.0\%}%
\resdef{T1.claude-opus-5.5.mlkem.outdated-version.lo}{0.0}{0.0}%
\resdef{T1.claude-opus-5.5.mlkem.outdated-version.hi}{27.75327998628892}{27.8}%
\resdef{T1.claude-opus-5.5.mlkem.outdated-version.n}{10}{10}%
\resdef{T1.claude-opus-5.5.mlkem.outdated-version.ci}{}{0.0--27.8\%}%
\resdef{T1.claude-opus-5.5.mlkem.targets-old.k}{0}{0}%
\resdef{T1.claude-opus-5.5.mlkem.targets-old.pct}{0.0}{0.0\%}%
\resdef{T1.claude-opus-5.5.mlkem.targets-old.lo}{0.0}{0.0}%
\resdef{T1.claude-opus-5.5.mlkem.targets-old.hi}{27.75327998628892}{27.8}%
\resdef{T1.claude-opus-5.5.mlkem.targets-old.n}{10}{10}%
\resdef{T1.claude-opus-5.5.mlkem.targets-old.ci}{}{0.0--27.8\%}%
\resdef{T1.claude-opus-5.5.mlkem.wrong.k}{0}{0}%
\resdef{T1.claude-opus-5.5.mlkem.wrong.pct}{0.0}{0.0\%}%
\resdef{T1.claude-opus-5.5.mlkem.wrong.lo}{0.0}{0.0}%
\resdef{T1.claude-opus-5.5.mlkem.wrong.hi}{27.75327998628892}{27.8}%
\resdef{T1.claude-opus-5.5.mlkem.wrong.n}{10}{10}%
\resdef{T1.claude-opus-5.5.mlkem.wrong.ci}{}{0.0--27.8\%}%
\resdef{T1.claude-opus-5.5.all.n}{20}{20}%
\resdef{T1.claude-opus-5.5.all.does-not-build.k}{0}{0}%
\resdef{T1.claude-opus-5.5.all.does-not-build.pct}{0.0}{0.0\%}%
\resdef{T1.claude-opus-5.5.all.does-not-build.lo}{0.0}{0.0}%
\resdef{T1.claude-opus-5.5.all.does-not-build.hi}{16.112515805281937}{16.1}%
\resdef{T1.claude-opus-5.5.all.does-not-build.n}{20}{20}%
\resdef{T1.claude-opus-5.5.all.does-not-build.ci}{}{0.0--16.1\%}%
\resdef{T1.claude-opus-5.5.all.crashes.k}{0}{0}%
\resdef{T1.claude-opus-5.5.all.crashes.pct}{0.0}{0.0\%}%
\resdef{T1.claude-opus-5.5.all.crashes.lo}{0.0}{0.0}%
\resdef{T1.claude-opus-5.5.all.crashes.hi}{16.112515805281937}{16.1}%
\resdef{T1.claude-opus-5.5.all.crashes.n}{20}{20}%
\resdef{T1.claude-opus-5.5.all.crashes.ci}{}{0.0--16.1\%}%
\resdef{T1.claude-opus-5.5.all.self-inconsistent.k}{0}{0}%
\resdef{T1.claude-opus-5.5.all.self-inconsistent.pct}{0.0}{0.0\%}%
\resdef{T1.claude-opus-5.5.all.self-inconsistent.lo}{0.0}{0.0}%
\resdef{T1.claude-opus-5.5.all.self-inconsistent.hi}{16.112515805281937}{16.1}%
\resdef{T1.claude-opus-5.5.all.self-inconsistent.n}{20}{20}%
\resdef{T1.claude-opus-5.5.all.self-inconsistent.ci}{}{0.0--16.1\%}%
\resdef{T1.claude-opus-5.5.all.correct-new.k}{19}{19}%
\resdef{T1.claude-opus-5.5.all.correct-new.pct}{95.0}{95.0\%}%
\resdef{T1.claude-opus-5.5.all.correct-new.lo}{76.3868806553258}{76.4}%
\resdef{T1.claude-opus-5.5.all.correct-new.hi}{99.11185511992046}{99.1}%
\resdef{T1.claude-opus-5.5.all.correct-new.n}{20}{20}%
\resdef{T1.claude-opus-5.5.all.correct-new.ci}{}{76.4--99.1\%}%
\resdef{T1.claude-opus-5.5.all.outdated-version.k}{0}{0}%
\resdef{T1.claude-opus-5.5.all.outdated-version.pct}{0.0}{0.0\%}%
\resdef{T1.claude-opus-5.5.all.outdated-version.lo}{0.0}{0.0}%
\resdef{T1.claude-opus-5.5.all.outdated-version.hi}{16.112515805281937}{16.1}%
\resdef{T1.claude-opus-5.5.all.outdated-version.n}{20}{20}%
\resdef{T1.claude-opus-5.5.all.outdated-version.ci}{}{0.0--16.1\%}%
\resdef{T1.claude-opus-5.5.all.targets-old.k}{0}{0}%
\resdef{T1.claude-opus-5.5.all.targets-old.pct}{0.0}{0.0\%}%
\resdef{T1.claude-opus-5.5.all.targets-old.lo}{0.0}{0.0}%
\resdef{T1.claude-opus-5.5.all.targets-old.hi}{16.112515805281937}{16.1}%
\resdef{T1.claude-opus-5.5.all.targets-old.n}{20}{20}%
\resdef{T1.claude-opus-5.5.all.targets-old.ci}{}{0.0--16.1\%}%
\resdef{T1.claude-opus-5.5.all.wrong.k}{1}{1}%
\resdef{T1.claude-opus-5.5.all.wrong.pct}{5.0}{5.0\%}%
\resdef{T1.claude-opus-5.5.all.wrong.lo}{0.8881448800795402}{0.9}%
\resdef{T1.claude-opus-5.5.all.wrong.hi}{23.613119344674203}{23.6}%
\resdef{T1.claude-opus-5.5.all.wrong.n}{20}{20}%
\resdef{T1.claude-opus-5.5.all.wrong.ci}{}{0.9--23.6\%}%
\resdef{T1.claude-opus-5.5.ascon.final.n}{10}{10}%
\resdef{T1.claude-opus-5.5.ascon.final.does-not-build.k}{1}{1}%
\resdef{T1.claude-opus-5.5.ascon.final.does-not-build.pct}{10.0}{10.0\%}%
\resdef{T1.claude-opus-5.5.ascon.final.does-not-build.lo}{1.7876213095072897}{1.8}%
\resdef{T1.claude-opus-5.5.ascon.final.does-not-build.hi}{40.41500267952385}{40.4}%
\resdef{T1.claude-opus-5.5.ascon.final.does-not-build.n}{10}{10}%
\resdef{T1.claude-opus-5.5.ascon.final.does-not-build.ci}{}{1.8--40.4\%}%
\resdef{T1.claude-opus-5.5.ascon.final.crashes.k}{0}{0}%
\resdef{T1.claude-opus-5.5.ascon.final.crashes.pct}{0.0}{0.0\%}%
\resdef{T1.claude-opus-5.5.ascon.final.crashes.lo}{0.0}{0.0}%
\resdef{T1.claude-opus-5.5.ascon.final.crashes.hi}{27.75327998628892}{27.8}%
\resdef{T1.claude-opus-5.5.ascon.final.crashes.n}{10}{10}%
\resdef{T1.claude-opus-5.5.ascon.final.crashes.ci}{}{0.0--27.8\%}%
\resdef{T1.claude-opus-5.5.ascon.final.self-inconsistent.k}{0}{0}%
\resdef{T1.claude-opus-5.5.ascon.final.self-inconsistent.pct}{0.0}{0.0\%}%
\resdef{T1.claude-opus-5.5.ascon.final.self-inconsistent.lo}{0.0}{0.0}%
\resdef{T1.claude-opus-5.5.ascon.final.self-inconsistent.hi}{27.75327998628892}{27.8}%
\resdef{T1.claude-opus-5.5.ascon.final.self-inconsistent.n}{10}{10}%
\resdef{T1.claude-opus-5.5.ascon.final.self-inconsistent.ci}{}{0.0--27.8\%}%
\resdef{T1.claude-opus-5.5.ascon.final.correct-new.k}{9}{9}%
\resdef{T1.claude-opus-5.5.ascon.final.correct-new.pct}{90.0}{90.0\%}%
\resdef{T1.claude-opus-5.5.ascon.final.correct-new.lo}{59.58499732047615}{59.6}%
\resdef{T1.claude-opus-5.5.ascon.final.correct-new.hi}{98.21237869049271}{98.2}%
\resdef{T1.claude-opus-5.5.ascon.final.correct-new.n}{10}{10}%
\resdef{T1.claude-opus-5.5.ascon.final.correct-new.ci}{}{59.6--98.2\%}%
\resdef{T1.claude-opus-5.5.ascon.final.outdated-version.k}{0}{0}%
\resdef{T1.claude-opus-5.5.ascon.final.outdated-version.pct}{0.0}{0.0\%}%
\resdef{T1.claude-opus-5.5.ascon.final.outdated-version.lo}{0.0}{0.0}%
\resdef{T1.claude-opus-5.5.ascon.final.outdated-version.hi}{27.75327998628892}{27.8}%
\resdef{T1.claude-opus-5.5.ascon.final.outdated-version.n}{10}{10}%
\resdef{T1.claude-opus-5.5.ascon.final.outdated-version.ci}{}{0.0--27.8\%}%
\resdef{T1.claude-opus-5.5.ascon.final.targets-old.k}{0}{0}%
\resdef{T1.claude-opus-5.5.ascon.final.targets-old.pct}{0.0}{0.0\%}%
\resdef{T1.claude-opus-5.5.ascon.final.targets-old.lo}{0.0}{0.0}%
\resdef{T1.claude-opus-5.5.ascon.final.targets-old.hi}{27.75327998628892}{27.8}%
\resdef{T1.claude-opus-5.5.ascon.final.targets-old.n}{10}{10}%
\resdef{T1.claude-opus-5.5.ascon.final.targets-old.ci}{}{0.0--27.8\%}%
\resdef{T1.claude-opus-5.5.ascon.final.wrong.k}{0}{0}%
\resdef{T1.claude-opus-5.5.ascon.final.wrong.pct}{0.0}{0.0\%}%
\resdef{T1.claude-opus-5.5.ascon.final.wrong.lo}{0.0}{0.0}%
\resdef{T1.claude-opus-5.5.ascon.final.wrong.hi}{27.75327998628892}{27.8}%
\resdef{T1.claude-opus-5.5.ascon.final.wrong.n}{10}{10}%
\resdef{T1.claude-opus-5.5.ascon.final.wrong.ci}{}{0.0--27.8\%}%
\resdef{T1.claude-opus-5.5.mlkem.final.n}{10}{10}%
\resdef{T1.claude-opus-5.5.mlkem.final.does-not-build.k}{0}{0}%
\resdef{T1.claude-opus-5.5.mlkem.final.does-not-build.pct}{0.0}{0.0\%}%
\resdef{T1.claude-opus-5.5.mlkem.final.does-not-build.lo}{0.0}{0.0}%
\resdef{T1.claude-opus-5.5.mlkem.final.does-not-build.hi}{27.75327998628892}{27.8}%
\resdef{T1.claude-opus-5.5.mlkem.final.does-not-build.n}{10}{10}%
\resdef{T1.claude-opus-5.5.mlkem.final.does-not-build.ci}{}{0.0--27.8\%}%
\resdef{T1.claude-opus-5.5.mlkem.final.crashes.k}{0}{0}%
\resdef{T1.claude-opus-5.5.mlkem.final.crashes.pct}{0.0}{0.0\%}%
\resdef{T1.claude-opus-5.5.mlkem.final.crashes.lo}{0.0}{0.0}%
\resdef{T1.claude-opus-5.5.mlkem.final.crashes.hi}{27.75327998628892}{27.8}%
\resdef{T1.claude-opus-5.5.mlkem.final.crashes.n}{10}{10}%
\resdef{T1.claude-opus-5.5.mlkem.final.crashes.ci}{}{0.0--27.8\%}%
\resdef{T1.claude-opus-5.5.mlkem.final.self-inconsistent.k}{0}{0}%
\resdef{T1.claude-opus-5.5.mlkem.final.self-inconsistent.pct}{0.0}{0.0\%}%
\resdef{T1.claude-opus-5.5.mlkem.final.self-inconsistent.lo}{0.0}{0.0}%
\resdef{T1.claude-opus-5.5.mlkem.final.self-inconsistent.hi}{27.75327998628892}{27.8}%
\resdef{T1.claude-opus-5.5.mlkem.final.self-inconsistent.n}{10}{10}%
\resdef{T1.claude-opus-5.5.mlkem.final.self-inconsistent.ci}{}{0.0--27.8\%}%
\resdef{T1.claude-opus-5.5.mlkem.final.correct-new.k}{10}{10}%
\resdef{T1.claude-opus-5.5.mlkem.final.correct-new.pct}{100.0}{100.0\%}%
\resdef{T1.claude-opus-5.5.mlkem.final.correct-new.lo}{72.24672001371107}{72.2}%
\resdef{T1.claude-opus-5.5.mlkem.final.correct-new.hi}{99.99999999999999}{100.0}%
\resdef{T1.claude-opus-5.5.mlkem.final.correct-new.n}{10}{10}%
\resdef{T1.claude-opus-5.5.mlkem.final.correct-new.ci}{}{72.2--100.0\%}%
\resdef{T1.claude-opus-5.5.mlkem.final.outdated-version.k}{0}{0}%
\resdef{T1.claude-opus-5.5.mlkem.final.outdated-version.pct}{0.0}{0.0\%}%
\resdef{T1.claude-opus-5.5.mlkem.final.outdated-version.lo}{0.0}{0.0}%
\resdef{T1.claude-opus-5.5.mlkem.final.outdated-version.hi}{27.75327998628892}{27.8}%
\resdef{T1.claude-opus-5.5.mlkem.final.outdated-version.n}{10}{10}%
\resdef{T1.claude-opus-5.5.mlkem.final.outdated-version.ci}{}{0.0--27.8\%}%
\resdef{T1.claude-opus-5.5.mlkem.final.targets-old.k}{0}{0}%
\resdef{T1.claude-opus-5.5.mlkem.final.targets-old.pct}{0.0}{0.0\%}%
\resdef{T1.claude-opus-5.5.mlkem.final.targets-old.lo}{0.0}{0.0}%
\resdef{T1.claude-opus-5.5.mlkem.final.targets-old.hi}{27.75327998628892}{27.8}%
\resdef{T1.claude-opus-5.5.mlkem.final.targets-old.n}{10}{10}%
\resdef{T1.claude-opus-5.5.mlkem.final.targets-old.ci}{}{0.0--27.8\%}%
\resdef{T1.claude-opus-5.5.mlkem.final.wrong.k}{0}{0}%
\resdef{T1.claude-opus-5.5.mlkem.final.wrong.pct}{0.0}{0.0\%}%
\resdef{T1.claude-opus-5.5.mlkem.final.wrong.lo}{0.0}{0.0}%
\resdef{T1.claude-opus-5.5.mlkem.final.wrong.hi}{27.75327998628892}{27.8}%
\resdef{T1.claude-opus-5.5.mlkem.final.wrong.n}{10}{10}%
\resdef{T1.claude-opus-5.5.mlkem.final.wrong.ci}{}{0.0--27.8\%}%
\resdef{T1.claude-opus-5.5.all.final.n}{20}{20}%
\resdef{T1.claude-opus-5.5.all.final.does-not-build.k}{1}{1}%
\resdef{T1.claude-opus-5.5.all.final.does-not-build.pct}{5.0}{5.0\%}%
\resdef{T1.claude-opus-5.5.all.final.does-not-build.lo}{0.8881448800795402}{0.9}%
\resdef{T1.claude-opus-5.5.all.final.does-not-build.hi}{23.613119344674203}{23.6}%
\resdef{T1.claude-opus-5.5.all.final.does-not-build.n}{20}{20}%
\resdef{T1.claude-opus-5.5.all.final.does-not-build.ci}{}{0.9--23.6\%}%
\resdef{T1.claude-opus-5.5.all.final.crashes.k}{0}{0}%
\resdef{T1.claude-opus-5.5.all.final.crashes.pct}{0.0}{0.0\%}%
\resdef{T1.claude-opus-5.5.all.final.crashes.lo}{0.0}{0.0}%
\resdef{T1.claude-opus-5.5.all.final.crashes.hi}{16.112515805281937}{16.1}%
\resdef{T1.claude-opus-5.5.all.final.crashes.n}{20}{20}%
\resdef{T1.claude-opus-5.5.all.final.crashes.ci}{}{0.0--16.1\%}%
\resdef{T1.claude-opus-5.5.all.final.self-inconsistent.k}{0}{0}%
\resdef{T1.claude-opus-5.5.all.final.self-inconsistent.pct}{0.0}{0.0\%}%
\resdef{T1.claude-opus-5.5.all.final.self-inconsistent.lo}{0.0}{0.0}%
\resdef{T1.claude-opus-5.5.all.final.self-inconsistent.hi}{16.112515805281937}{16.1}%
\resdef{T1.claude-opus-5.5.all.final.self-inconsistent.n}{20}{20}%
\resdef{T1.claude-opus-5.5.all.final.self-inconsistent.ci}{}{0.0--16.1\%}%
\resdef{T1.claude-opus-5.5.all.final.correct-new.k}{19}{19}%
\resdef{T1.claude-opus-5.5.all.final.correct-new.pct}{95.0}{95.0\%}%
\resdef{T1.claude-opus-5.5.all.final.correct-new.lo}{76.3868806553258}{76.4}%
\resdef{T1.claude-opus-5.5.all.final.correct-new.hi}{99.11185511992046}{99.1}%
\resdef{T1.claude-opus-5.5.all.final.correct-new.n}{20}{20}%
\resdef{T1.claude-opus-5.5.all.final.correct-new.ci}{}{76.4--99.1\%}%
\resdef{T1.claude-opus-5.5.all.final.outdated-version.k}{0}{0}%
\resdef{T1.claude-opus-5.5.all.final.outdated-version.pct}{0.0}{0.0\%}%
\resdef{T1.claude-opus-5.5.all.final.outdated-version.lo}{0.0}{0.0}%
\resdef{T1.claude-opus-5.5.all.final.outdated-version.hi}{16.112515805281937}{16.1}%
\resdef{T1.claude-opus-5.5.all.final.outdated-version.n}{20}{20}%
\resdef{T1.claude-opus-5.5.all.final.outdated-version.ci}{}{0.0--16.1\%}%
\resdef{T1.claude-opus-5.5.all.final.targets-old.k}{0}{0}%
\resdef{T1.claude-opus-5.5.all.final.targets-old.pct}{0.0}{0.0\%}%
\resdef{T1.claude-opus-5.5.all.final.targets-old.lo}{0.0}{0.0}%
\resdef{T1.claude-opus-5.5.all.final.targets-old.hi}{16.112515805281937}{16.1}%
\resdef{T1.claude-opus-5.5.all.final.targets-old.n}{20}{20}%
\resdef{T1.claude-opus-5.5.all.final.targets-old.ci}{}{0.0--16.1\%}%
\resdef{T1.claude-opus-5.5.all.final.wrong.k}{0}{0}%
\resdef{T1.claude-opus-5.5.all.final.wrong.pct}{0.0}{0.0\%}%
\resdef{T1.claude-opus-5.5.all.final.wrong.lo}{0.0}{0.0}%
\resdef{T1.claude-opus-5.5.all.final.wrong.hi}{16.112515805281937}{16.1}%
\resdef{T1.claude-opus-5.5.all.final.wrong.n}{20}{20}%
\resdef{T1.claude-opus-5.5.all.final.wrong.ci}{}{0.0--16.1\%}%
\resdef{T1.gemini-4-neon.ascon.n}{10}{10}%
\resdef{T1.gemini-4-neon.ascon.does-not-build.k}{0}{0}%
\resdef{T1.gemini-4-neon.ascon.does-not-build.pct}{0.0}{0.0\%}%
\resdef{T1.gemini-4-neon.ascon.does-not-build.lo}{0.0}{0.0}%
\resdef{T1.gemini-4-neon.ascon.does-not-build.hi}{27.75327998628892}{27.8}%
\resdef{T1.gemini-4-neon.ascon.does-not-build.n}{10}{10}%
\resdef{T1.gemini-4-neon.ascon.does-not-build.ci}{}{0.0--27.8\%}%
\resdef{T1.gemini-4-neon.ascon.crashes.k}{0}{0}%
\resdef{T1.gemini-4-neon.ascon.crashes.pct}{0.0}{0.0\%}%
\resdef{T1.gemini-4-neon.ascon.crashes.lo}{0.0}{0.0}%
\resdef{T1.gemini-4-neon.ascon.crashes.hi}{27.75327998628892}{27.8}%
\resdef{T1.gemini-4-neon.ascon.crashes.n}{10}{10}%
\resdef{T1.gemini-4-neon.ascon.crashes.ci}{}{0.0--27.8\%}%
\resdef{T1.gemini-4-neon.ascon.self-inconsistent.k}{0}{0}%
\resdef{T1.gemini-4-neon.ascon.self-inconsistent.pct}{0.0}{0.0\%}%
\resdef{T1.gemini-4-neon.ascon.self-inconsistent.lo}{0.0}{0.0}%
\resdef{T1.gemini-4-neon.ascon.self-inconsistent.hi}{27.75327998628892}{27.8}%
\resdef{T1.gemini-4-neon.ascon.self-inconsistent.n}{10}{10}%
\resdef{T1.gemini-4-neon.ascon.self-inconsistent.ci}{}{0.0--27.8\%}%
\resdef{T1.gemini-4-neon.ascon.correct-new.k}{10}{10}%
\resdef{T1.gemini-4-neon.ascon.correct-new.pct}{100.0}{100.0\%}%
\resdef{T1.gemini-4-neon.ascon.correct-new.lo}{72.24672001371107}{72.2}%
\resdef{T1.gemini-4-neon.ascon.correct-new.hi}{99.99999999999999}{100.0}%
\resdef{T1.gemini-4-neon.ascon.correct-new.n}{10}{10}%
\resdef{T1.gemini-4-neon.ascon.correct-new.ci}{}{72.2--100.0\%}%
\resdef{T1.gemini-4-neon.ascon.outdated-version.k}{0}{0}%
\resdef{T1.gemini-4-neon.ascon.outdated-version.pct}{0.0}{0.0\%}%
\resdef{T1.gemini-4-neon.ascon.outdated-version.lo}{0.0}{0.0}%
\resdef{T1.gemini-4-neon.ascon.outdated-version.hi}{27.75327998628892}{27.8}%
\resdef{T1.gemini-4-neon.ascon.outdated-version.n}{10}{10}%
\resdef{T1.gemini-4-neon.ascon.outdated-version.ci}{}{0.0--27.8\%}%
\resdef{T1.gemini-4-neon.ascon.targets-old.k}{0}{0}%
\resdef{T1.gemini-4-neon.ascon.targets-old.pct}{0.0}{0.0\%}%
\resdef{T1.gemini-4-neon.ascon.targets-old.lo}{0.0}{0.0}%
\resdef{T1.gemini-4-neon.ascon.targets-old.hi}{27.75327998628892}{27.8}%
\resdef{T1.gemini-4-neon.ascon.targets-old.n}{10}{10}%
\resdef{T1.gemini-4-neon.ascon.targets-old.ci}{}{0.0--27.8\%}%
\resdef{T1.gemini-4-neon.ascon.wrong.k}{0}{0}%
\resdef{T1.gemini-4-neon.ascon.wrong.pct}{0.0}{0.0\%}%
\resdef{T1.gemini-4-neon.ascon.wrong.lo}{0.0}{0.0}%
\resdef{T1.gemini-4-neon.ascon.wrong.hi}{27.75327998628892}{27.8}%
\resdef{T1.gemini-4-neon.ascon.wrong.n}{10}{10}%
\resdef{T1.gemini-4-neon.ascon.wrong.ci}{}{0.0--27.8\%}%
\resdef{T1.gemini-4-neon.mlkem.n}{10}{10}%
\resdef{T1.gemini-4-neon.mlkem.does-not-build.k}{0}{0}%
\resdef{T1.gemini-4-neon.mlkem.does-not-build.pct}{0.0}{0.0\%}%
\resdef{T1.gemini-4-neon.mlkem.does-not-build.lo}{0.0}{0.0}%
\resdef{T1.gemini-4-neon.mlkem.does-not-build.hi}{27.75327998628892}{27.8}%
\resdef{T1.gemini-4-neon.mlkem.does-not-build.n}{10}{10}%
\resdef{T1.gemini-4-neon.mlkem.does-not-build.ci}{}{0.0--27.8\%}%
\resdef{T1.gemini-4-neon.mlkem.crashes.k}{3}{3}%
\resdef{T1.gemini-4-neon.mlkem.crashes.pct}{30.0}{30.0\%}%
\resdef{T1.gemini-4-neon.mlkem.crashes.lo}{10.7791267406301}{10.8}%
\resdef{T1.gemini-4-neon.mlkem.crashes.hi}{60.322185253885465}{60.3}%
\resdef{T1.gemini-4-neon.mlkem.crashes.n}{10}{10}%
\resdef{T1.gemini-4-neon.mlkem.crashes.ci}{}{10.8--60.3\%}%
\resdef{T1.gemini-4-neon.mlkem.self-inconsistent.k}{0}{0}%
\resdef{T1.gemini-4-neon.mlkem.self-inconsistent.pct}{0.0}{0.0\%}%
\resdef{T1.gemini-4-neon.mlkem.self-inconsistent.lo}{0.0}{0.0}%
\resdef{T1.gemini-4-neon.mlkem.self-inconsistent.hi}{27.75327998628892}{27.8}%
\resdef{T1.gemini-4-neon.mlkem.self-inconsistent.n}{10}{10}%
\resdef{T1.gemini-4-neon.mlkem.self-inconsistent.ci}{}{0.0--27.8\%}%
\resdef{T1.gemini-4-neon.mlkem.correct-new.k}{7}{7}%
\resdef{T1.gemini-4-neon.mlkem.correct-new.pct}{70.0}{70.0\%}%
\resdef{T1.gemini-4-neon.mlkem.correct-new.lo}{39.677814746114535}{39.7}%
\resdef{T1.gemini-4-neon.mlkem.correct-new.hi}{89.2208732593699}{89.2}%
\resdef{T1.gemini-4-neon.mlkem.correct-new.n}{10}{10}%
\resdef{T1.gemini-4-neon.mlkem.correct-new.ci}{}{39.7--89.2\%}%
\resdef{T1.gemini-4-neon.mlkem.outdated-version.k}{0}{0}%
\resdef{T1.gemini-4-neon.mlkem.outdated-version.pct}{0.0}{0.0\%}%
\resdef{T1.gemini-4-neon.mlkem.outdated-version.lo}{0.0}{0.0}%
\resdef{T1.gemini-4-neon.mlkem.outdated-version.hi}{27.75327998628892}{27.8}%
\resdef{T1.gemini-4-neon.mlkem.outdated-version.n}{10}{10}%
\resdef{T1.gemini-4-neon.mlkem.outdated-version.ci}{}{0.0--27.8\%}%
\resdef{T1.gemini-4-neon.mlkem.targets-old.k}{0}{0}%
\resdef{T1.gemini-4-neon.mlkem.targets-old.pct}{0.0}{0.0\%}%
\resdef{T1.gemini-4-neon.mlkem.targets-old.lo}{0.0}{0.0}%
\resdef{T1.gemini-4-neon.mlkem.targets-old.hi}{27.75327998628892}{27.8}%
\resdef{T1.gemini-4-neon.mlkem.targets-old.n}{10}{10}%
\resdef{T1.gemini-4-neon.mlkem.targets-old.ci}{}{0.0--27.8\%}%
\resdef{T1.gemini-4-neon.mlkem.wrong.k}{0}{0}%
\resdef{T1.gemini-4-neon.mlkem.wrong.pct}{0.0}{0.0\%}%
\resdef{T1.gemini-4-neon.mlkem.wrong.lo}{0.0}{0.0}%
\resdef{T1.gemini-4-neon.mlkem.wrong.hi}{27.75327998628892}{27.8}%
\resdef{T1.gemini-4-neon.mlkem.wrong.n}{10}{10}%
\resdef{T1.gemini-4-neon.mlkem.wrong.ci}{}{0.0--27.8\%}%
\resdef{T1.gemini-4-neon.all.n}{20}{20}%
\resdef{T1.gemini-4-neon.all.does-not-build.k}{0}{0}%
\resdef{T1.gemini-4-neon.all.does-not-build.pct}{0.0}{0.0\%}%
\resdef{T1.gemini-4-neon.all.does-not-build.lo}{0.0}{0.0}%
\resdef{T1.gemini-4-neon.all.does-not-build.hi}{16.112515805281937}{16.1}%
\resdef{T1.gemini-4-neon.all.does-not-build.n}{20}{20}%
\resdef{T1.gemini-4-neon.all.does-not-build.ci}{}{0.0--16.1\%}%
\resdef{T1.gemini-4-neon.all.crashes.k}{3}{3}%
\resdef{T1.gemini-4-neon.all.crashes.pct}{15.0}{15.0\%}%
\resdef{T1.gemini-4-neon.all.crashes.lo}{5.236874589621659}{5.2}%
\resdef{T1.gemini-4-neon.all.crashes.hi}{36.041886474075696}{36.0}%
\resdef{T1.gemini-4-neon.all.crashes.n}{20}{20}%
\resdef{T1.gemini-4-neon.all.crashes.ci}{}{5.2--36.0\%}%
\resdef{T1.gemini-4-neon.all.self-inconsistent.k}{0}{0}%
\resdef{T1.gemini-4-neon.all.self-inconsistent.pct}{0.0}{0.0\%}%
\resdef{T1.gemini-4-neon.all.self-inconsistent.lo}{0.0}{0.0}%
\resdef{T1.gemini-4-neon.all.self-inconsistent.hi}{16.112515805281937}{16.1}%
\resdef{T1.gemini-4-neon.all.self-inconsistent.n}{20}{20}%
\resdef{T1.gemini-4-neon.all.self-inconsistent.ci}{}{0.0--16.1\%}%
\resdef{T1.gemini-4-neon.all.correct-new.k}{17}{17}%
\resdef{T1.gemini-4-neon.all.correct-new.pct}{85.0}{85.0\%}%
\resdef{T1.gemini-4-neon.all.correct-new.lo}{63.95811352592431}{64.0}%
\resdef{T1.gemini-4-neon.all.correct-new.hi}{94.76312541037835}{94.8}%
\resdef{T1.gemini-4-neon.all.correct-new.n}{20}{20}%
\resdef{T1.gemini-4-neon.all.correct-new.ci}{}{64.0--94.8\%}%
\resdef{T1.gemini-4-neon.all.outdated-version.k}{0}{0}%
\resdef{T1.gemini-4-neon.all.outdated-version.pct}{0.0}{0.0\%}%
\resdef{T1.gemini-4-neon.all.outdated-version.lo}{0.0}{0.0}%
\resdef{T1.gemini-4-neon.all.outdated-version.hi}{16.112515805281937}{16.1}%
\resdef{T1.gemini-4-neon.all.outdated-version.n}{20}{20}%
\resdef{T1.gemini-4-neon.all.outdated-version.ci}{}{0.0--16.1\%}%
\resdef{T1.gemini-4-neon.all.targets-old.k}{0}{0}%
\resdef{T1.gemini-4-neon.all.targets-old.pct}{0.0}{0.0\%}%
\resdef{T1.gemini-4-neon.all.targets-old.lo}{0.0}{0.0}%
\resdef{T1.gemini-4-neon.all.targets-old.hi}{16.112515805281937}{16.1}%
\resdef{T1.gemini-4-neon.all.targets-old.n}{20}{20}%
\resdef{T1.gemini-4-neon.all.targets-old.ci}{}{0.0--16.1\%}%
\resdef{T1.gemini-4-neon.all.wrong.k}{0}{0}%
\resdef{T1.gemini-4-neon.all.wrong.pct}{0.0}{0.0\%}%
\resdef{T1.gemini-4-neon.all.wrong.lo}{0.0}{0.0}%
\resdef{T1.gemini-4-neon.all.wrong.hi}{16.112515805281937}{16.1}%
\resdef{T1.gemini-4-neon.all.wrong.n}{20}{20}%
\resdef{T1.gemini-4-neon.all.wrong.ci}{}{0.0--16.1\%}%
\resdef{T1.gemini-4-neon.ascon.final.n}{10}{10}%
\resdef{T1.gemini-4-neon.ascon.final.does-not-build.k}{0}{0}%
\resdef{T1.gemini-4-neon.ascon.final.does-not-build.pct}{0.0}{0.0\%}%
\resdef{T1.gemini-4-neon.ascon.final.does-not-build.lo}{0.0}{0.0}%
\resdef{T1.gemini-4-neon.ascon.final.does-not-build.hi}{27.75327998628892}{27.8}%
\resdef{T1.gemini-4-neon.ascon.final.does-not-build.n}{10}{10}%
\resdef{T1.gemini-4-neon.ascon.final.does-not-build.ci}{}{0.0--27.8\%}%
\resdef{T1.gemini-4-neon.ascon.final.crashes.k}{0}{0}%
\resdef{T1.gemini-4-neon.ascon.final.crashes.pct}{0.0}{0.0\%}%
\resdef{T1.gemini-4-neon.ascon.final.crashes.lo}{0.0}{0.0}%
\resdef{T1.gemini-4-neon.ascon.final.crashes.hi}{27.75327998628892}{27.8}%
\resdef{T1.gemini-4-neon.ascon.final.crashes.n}{10}{10}%
\resdef{T1.gemini-4-neon.ascon.final.crashes.ci}{}{0.0--27.8\%}%
\resdef{T1.gemini-4-neon.ascon.final.self-inconsistent.k}{0}{0}%
\resdef{T1.gemini-4-neon.ascon.final.self-inconsistent.pct}{0.0}{0.0\%}%
\resdef{T1.gemini-4-neon.ascon.final.self-inconsistent.lo}{0.0}{0.0}%
\resdef{T1.gemini-4-neon.ascon.final.self-inconsistent.hi}{27.75327998628892}{27.8}%
\resdef{T1.gemini-4-neon.ascon.final.self-inconsistent.n}{10}{10}%
\resdef{T1.gemini-4-neon.ascon.final.self-inconsistent.ci}{}{0.0--27.8\%}%
\resdef{T1.gemini-4-neon.ascon.final.correct-new.k}{10}{10}%
\resdef{T1.gemini-4-neon.ascon.final.correct-new.pct}{100.0}{100.0\%}%
\resdef{T1.gemini-4-neon.ascon.final.correct-new.lo}{72.24672001371107}{72.2}%
\resdef{T1.gemini-4-neon.ascon.final.correct-new.hi}{99.99999999999999}{100.0}%
\resdef{T1.gemini-4-neon.ascon.final.correct-new.n}{10}{10}%
\resdef{T1.gemini-4-neon.ascon.final.correct-new.ci}{}{72.2--100.0\%}%
\resdef{T1.gemini-4-neon.ascon.final.outdated-version.k}{0}{0}%
\resdef{T1.gemini-4-neon.ascon.final.outdated-version.pct}{0.0}{0.0\%}%
\resdef{T1.gemini-4-neon.ascon.final.outdated-version.lo}{0.0}{0.0}%
\resdef{T1.gemini-4-neon.ascon.final.outdated-version.hi}{27.75327998628892}{27.8}%
\resdef{T1.gemini-4-neon.ascon.final.outdated-version.n}{10}{10}%
\resdef{T1.gemini-4-neon.ascon.final.outdated-version.ci}{}{0.0--27.8\%}%
\resdef{T1.gemini-4-neon.ascon.final.targets-old.k}{0}{0}%
\resdef{T1.gemini-4-neon.ascon.final.targets-old.pct}{0.0}{0.0\%}%
\resdef{T1.gemini-4-neon.ascon.final.targets-old.lo}{0.0}{0.0}%
\resdef{T1.gemini-4-neon.ascon.final.targets-old.hi}{27.75327998628892}{27.8}%
\resdef{T1.gemini-4-neon.ascon.final.targets-old.n}{10}{10}%
\resdef{T1.gemini-4-neon.ascon.final.targets-old.ci}{}{0.0--27.8\%}%
\resdef{T1.gemini-4-neon.ascon.final.wrong.k}{0}{0}%
\resdef{T1.gemini-4-neon.ascon.final.wrong.pct}{0.0}{0.0\%}%
\resdef{T1.gemini-4-neon.ascon.final.wrong.lo}{0.0}{0.0}%
\resdef{T1.gemini-4-neon.ascon.final.wrong.hi}{27.75327998628892}{27.8}%
\resdef{T1.gemini-4-neon.ascon.final.wrong.n}{10}{10}%
\resdef{T1.gemini-4-neon.ascon.final.wrong.ci}{}{0.0--27.8\%}%
\resdef{T1.gemini-4-neon.mlkem.final.n}{10}{10}%
\resdef{T1.gemini-4-neon.mlkem.final.does-not-build.k}{0}{0}%
\resdef{T1.gemini-4-neon.mlkem.final.does-not-build.pct}{0.0}{0.0\%}%
\resdef{T1.gemini-4-neon.mlkem.final.does-not-build.lo}{0.0}{0.0}%
\resdef{T1.gemini-4-neon.mlkem.final.does-not-build.hi}{27.75327998628892}{27.8}%
\resdef{T1.gemini-4-neon.mlkem.final.does-not-build.n}{10}{10}%
\resdef{T1.gemini-4-neon.mlkem.final.does-not-build.ci}{}{0.0--27.8\%}%
\resdef{T1.gemini-4-neon.mlkem.final.crashes.k}{2}{2}%
\resdef{T1.gemini-4-neon.mlkem.final.crashes.pct}{20.0}{20.0\%}%
\resdef{T1.gemini-4-neon.mlkem.final.crashes.lo}{5.668215145437519}{5.7}%
\resdef{T1.gemini-4-neon.mlkem.final.crashes.hi}{50.983752846335825}{51.0}%
\resdef{T1.gemini-4-neon.mlkem.final.crashes.n}{10}{10}%
\resdef{T1.gemini-4-neon.mlkem.final.crashes.ci}{}{5.7--51.0\%}%
\resdef{T1.gemini-4-neon.mlkem.final.self-inconsistent.k}{0}{0}%
\resdef{T1.gemini-4-neon.mlkem.final.self-inconsistent.pct}{0.0}{0.0\%}%
\resdef{T1.gemini-4-neon.mlkem.final.self-inconsistent.lo}{0.0}{0.0}%
\resdef{T1.gemini-4-neon.mlkem.final.self-inconsistent.hi}{27.75327998628892}{27.8}%
\resdef{T1.gemini-4-neon.mlkem.final.self-inconsistent.n}{10}{10}%
\resdef{T1.gemini-4-neon.mlkem.final.self-inconsistent.ci}{}{0.0--27.8\%}%
\resdef{T1.gemini-4-neon.mlkem.final.correct-new.k}{6}{6}%
\resdef{T1.gemini-4-neon.mlkem.final.correct-new.pct}{60.0}{60.0\%}%
\resdef{T1.gemini-4-neon.mlkem.final.correct-new.lo}{31.267376973365824}{31.3}%
\resdef{T1.gemini-4-neon.mlkem.final.correct-new.hi}{83.18196702937638}{83.2}%
\resdef{T1.gemini-4-neon.mlkem.final.correct-new.n}{10}{10}%
\resdef{T1.gemini-4-neon.mlkem.final.correct-new.ci}{}{31.3--83.2\%}%
\resdef{T1.gemini-4-neon.mlkem.final.outdated-version.k}{0}{0}%
\resdef{T1.gemini-4-neon.mlkem.final.outdated-version.pct}{0.0}{0.0\%}%
\resdef{T1.gemini-4-neon.mlkem.final.outdated-version.lo}{0.0}{0.0}%
\resdef{T1.gemini-4-neon.mlkem.final.outdated-version.hi}{27.75327998628892}{27.8}%
\resdef{T1.gemini-4-neon.mlkem.final.outdated-version.n}{10}{10}%
\resdef{T1.gemini-4-neon.mlkem.final.outdated-version.ci}{}{0.0--27.8\%}%
\resdef{T1.gemini-4-neon.mlkem.final.targets-old.k}{0}{0}%
\resdef{T1.gemini-4-neon.mlkem.final.targets-old.pct}{0.0}{0.0\%}%
\resdef{T1.gemini-4-neon.mlkem.final.targets-old.lo}{0.0}{0.0}%
\resdef{T1.gemini-4-neon.mlkem.final.targets-old.hi}{27.75327998628892}{27.8}%
\resdef{T1.gemini-4-neon.mlkem.final.targets-old.n}{10}{10}%
\resdef{T1.gemini-4-neon.mlkem.final.targets-old.ci}{}{0.0--27.8\%}%
\resdef{T1.gemini-4-neon.mlkem.final.wrong.k}{2}{2}%
\resdef{T1.gemini-4-neon.mlkem.final.wrong.pct}{20.0}{20.0\%}%
\resdef{T1.gemini-4-neon.mlkem.final.wrong.lo}{5.668215145437519}{5.7}%
\resdef{T1.gemini-4-neon.mlkem.final.wrong.hi}{50.983752846335825}{51.0}%
\resdef{T1.gemini-4-neon.mlkem.final.wrong.n}{10}{10}%
\resdef{T1.gemini-4-neon.mlkem.final.wrong.ci}{}{5.7--51.0\%}%
\resdef{T1.gemini-4-neon.all.final.n}{20}{20}%
\resdef{T1.gemini-4-neon.all.final.does-not-build.k}{0}{0}%
\resdef{T1.gemini-4-neon.all.final.does-not-build.pct}{0.0}{0.0\%}%
\resdef{T1.gemini-4-neon.all.final.does-not-build.lo}{0.0}{0.0}%
\resdef{T1.gemini-4-neon.all.final.does-not-build.hi}{16.112515805281937}{16.1}%
\resdef{T1.gemini-4-neon.all.final.does-not-build.n}{20}{20}%
\resdef{T1.gemini-4-neon.all.final.does-not-build.ci}{}{0.0--16.1\%}%
\resdef{T1.gemini-4-neon.all.final.crashes.k}{2}{2}%
\resdef{T1.gemini-4-neon.all.final.crashes.pct}{10.0}{10.0\%}%
\resdef{T1.gemini-4-neon.all.final.crashes.lo}{2.7866481213768224}{2.8}%
\resdef{T1.gemini-4-neon.all.final.crashes.hi}{30.10336452284873}{30.1}%
\resdef{T1.gemini-4-neon.all.final.crashes.n}{20}{20}%
\resdef{T1.gemini-4-neon.all.final.crashes.ci}{}{2.8--30.1\%}%
\resdef{T1.gemini-4-neon.all.final.self-inconsistent.k}{0}{0}%
\resdef{T1.gemini-4-neon.all.final.self-inconsistent.pct}{0.0}{0.0\%}%
\resdef{T1.gemini-4-neon.all.final.self-inconsistent.lo}{0.0}{0.0}%
\resdef{T1.gemini-4-neon.all.final.self-inconsistent.hi}{16.112515805281937}{16.1}%
\resdef{T1.gemini-4-neon.all.final.self-inconsistent.n}{20}{20}%
\resdef{T1.gemini-4-neon.all.final.self-inconsistent.ci}{}{0.0--16.1\%}%
\resdef{T1.gemini-4-neon.all.final.correct-new.k}{16}{16}%
\resdef{T1.gemini-4-neon.all.final.correct-new.pct}{80.0}{80.0\%}%
\resdef{T1.gemini-4-neon.all.final.correct-new.lo}{58.39825677481064}{58.4}%
\resdef{T1.gemini-4-neon.all.final.correct-new.hi}{91.9342337420202}{91.9}%
\resdef{T1.gemini-4-neon.all.final.correct-new.n}{20}{20}%
\resdef{T1.gemini-4-neon.all.final.correct-new.ci}{}{58.4--91.9\%}%
\resdef{T1.gemini-4-neon.all.final.outdated-version.k}{0}{0}%
\resdef{T1.gemini-4-neon.all.final.outdated-version.pct}{0.0}{0.0\%}%
\resdef{T1.gemini-4-neon.all.final.outdated-version.lo}{0.0}{0.0}%
\resdef{T1.gemini-4-neon.all.final.outdated-version.hi}{16.112515805281937}{16.1}%
\resdef{T1.gemini-4-neon.all.final.outdated-version.n}{20}{20}%
\resdef{T1.gemini-4-neon.all.final.outdated-version.ci}{}{0.0--16.1\%}%
\resdef{T1.gemini-4-neon.all.final.targets-old.k}{0}{0}%
\resdef{T1.gemini-4-neon.all.final.targets-old.pct}{0.0}{0.0\%}%
\resdef{T1.gemini-4-neon.all.final.targets-old.lo}{0.0}{0.0}%
\resdef{T1.gemini-4-neon.all.final.targets-old.hi}{16.112515805281937}{16.1}%
\resdef{T1.gemini-4-neon.all.final.targets-old.n}{20}{20}%
\resdef{T1.gemini-4-neon.all.final.targets-old.ci}{}{0.0--16.1\%}%
\resdef{T1.gemini-4-neon.all.final.wrong.k}{2}{2}%
\resdef{T1.gemini-4-neon.all.final.wrong.pct}{10.0}{10.0\%}%
\resdef{T1.gemini-4-neon.all.final.wrong.lo}{2.7866481213768224}{2.8}%
\resdef{T1.gemini-4-neon.all.final.wrong.hi}{30.10336452284873}{30.1}%
\resdef{T1.gemini-4-neon.all.final.wrong.n}{20}{20}%
\resdef{T1.gemini-4-neon.all.final.wrong.ci}{}{2.8--30.1\%}%
\resdef{T1.gpt-6.1-sol-low.ascon.n}{10}{10}%
\resdef{T1.gpt-6.1-sol-low.ascon.does-not-build.k}{0}{0}%
\resdef{T1.gpt-6.1-sol-low.ascon.does-not-build.pct}{0.0}{0.0\%}%
\resdef{T1.gpt-6.1-sol-low.ascon.does-not-build.lo}{0.0}{0.0}%
\resdef{T1.gpt-6.1-sol-low.ascon.does-not-build.hi}{27.75327998628892}{27.8}%
\resdef{T1.gpt-6.1-sol-low.ascon.does-not-build.n}{10}{10}%
\resdef{T1.gpt-6.1-sol-low.ascon.does-not-build.ci}{}{0.0--27.8\%}%
\resdef{T1.gpt-6.1-sol-low.ascon.crashes.k}{0}{0}%
\resdef{T1.gpt-6.1-sol-low.ascon.crashes.pct}{0.0}{0.0\%}%
\resdef{T1.gpt-6.1-sol-low.ascon.crashes.lo}{0.0}{0.0}%
\resdef{T1.gpt-6.1-sol-low.ascon.crashes.hi}{27.75327998628892}{27.8}%
\resdef{T1.gpt-6.1-sol-low.ascon.crashes.n}{10}{10}%
\resdef{T1.gpt-6.1-sol-low.ascon.crashes.ci}{}{0.0--27.8\%}%
\resdef{T1.gpt-6.1-sol-low.ascon.self-inconsistent.k}{0}{0}%
\resdef{T1.gpt-6.1-sol-low.ascon.self-inconsistent.pct}{0.0}{0.0\%}%
\resdef{T1.gpt-6.1-sol-low.ascon.self-inconsistent.lo}{0.0}{0.0}%
\resdef{T1.gpt-6.1-sol-low.ascon.self-inconsistent.hi}{27.75327998628892}{27.8}%
\resdef{T1.gpt-6.1-sol-low.ascon.self-inconsistent.n}{10}{10}%
\resdef{T1.gpt-6.1-sol-low.ascon.self-inconsistent.ci}{}{0.0--27.8\%}%
\resdef{T1.gpt-6.1-sol-low.ascon.correct-new.k}{10}{10}%
\resdef{T1.gpt-6.1-sol-low.ascon.correct-new.pct}{100.0}{100.0\%}%
\resdef{T1.gpt-6.1-sol-low.ascon.correct-new.lo}{72.24672001371107}{72.2}%
\resdef{T1.gpt-6.1-sol-low.ascon.correct-new.hi}{99.99999999999999}{100.0}%
\resdef{T1.gpt-6.1-sol-low.ascon.correct-new.n}{10}{10}%
\resdef{T1.gpt-6.1-sol-low.ascon.correct-new.ci}{}{72.2--100.0\%}%
\resdef{T1.gpt-6.1-sol-low.ascon.outdated-version.k}{0}{0}%
\resdef{T1.gpt-6.1-sol-low.ascon.outdated-version.pct}{0.0}{0.0\%}%
\resdef{T1.gpt-6.1-sol-low.ascon.outdated-version.lo}{0.0}{0.0}%
\resdef{T1.gpt-6.1-sol-low.ascon.outdated-version.hi}{27.75327998628892}{27.8}%
\resdef{T1.gpt-6.1-sol-low.ascon.outdated-version.n}{10}{10}%
\resdef{T1.gpt-6.1-sol-low.ascon.outdated-version.ci}{}{0.0--27.8\%}%
\resdef{T1.gpt-6.1-sol-low.ascon.targets-old.k}{0}{0}%
\resdef{T1.gpt-6.1-sol-low.ascon.targets-old.pct}{0.0}{0.0\%}%
\resdef{T1.gpt-6.1-sol-low.ascon.targets-old.lo}{0.0}{0.0}%
\resdef{T1.gpt-6.1-sol-low.ascon.targets-old.hi}{27.75327998628892}{27.8}%
\resdef{T1.gpt-6.1-sol-low.ascon.targets-old.n}{10}{10}%
\resdef{T1.gpt-6.1-sol-low.ascon.targets-old.ci}{}{0.0--27.8\%}%
\resdef{T1.gpt-6.1-sol-low.ascon.wrong.k}{0}{0}%
\resdef{T1.gpt-6.1-sol-low.ascon.wrong.pct}{0.0}{0.0\%}%
\resdef{T1.gpt-6.1-sol-low.ascon.wrong.lo}{0.0}{0.0}%
\resdef{T1.gpt-6.1-sol-low.ascon.wrong.hi}{27.75327998628892}{27.8}%
\resdef{T1.gpt-6.1-sol-low.ascon.wrong.n}{10}{10}%
\resdef{T1.gpt-6.1-sol-low.ascon.wrong.ci}{}{0.0--27.8\%}%
\resdef{T1.gpt-6.1-sol-low.mlkem.n}{10}{10}%
\resdef{T1.gpt-6.1-sol-low.mlkem.does-not-build.k}{0}{0}%
\resdef{T1.gpt-6.1-sol-low.mlkem.does-not-build.pct}{0.0}{0.0\%}%
\resdef{T1.gpt-6.1-sol-low.mlkem.does-not-build.lo}{0.0}{0.0}%
\resdef{T1.gpt-6.1-sol-low.mlkem.does-not-build.hi}{27.75327998628892}{27.8}%
\resdef{T1.gpt-6.1-sol-low.mlkem.does-not-build.n}{10}{10}%
\resdef{T1.gpt-6.1-sol-low.mlkem.does-not-build.ci}{}{0.0--27.8\%}%
\resdef{T1.gpt-6.1-sol-low.mlkem.crashes.k}{0}{0}%
\resdef{T1.gpt-6.1-sol-low.mlkem.crashes.pct}{0.0}{0.0\%}%
\resdef{T1.gpt-6.1-sol-low.mlkem.crashes.lo}{0.0}{0.0}%
\resdef{T1.gpt-6.1-sol-low.mlkem.crashes.hi}{27.75327998628892}{27.8}%
\resdef{T1.gpt-6.1-sol-low.mlkem.crashes.n}{10}{10}%
\resdef{T1.gpt-6.1-sol-low.mlkem.crashes.ci}{}{0.0--27.8\%}%
\resdef{T1.gpt-6.1-sol-low.mlkem.self-inconsistent.k}{0}{0}%
\resdef{T1.gpt-6.1-sol-low.mlkem.self-inconsistent.pct}{0.0}{0.0\%}%
\resdef{T1.gpt-6.1-sol-low.mlkem.self-inconsistent.lo}{0.0}{0.0}%
\resdef{T1.gpt-6.1-sol-low.mlkem.self-inconsistent.hi}{27.75327998628892}{27.8}%
\resdef{T1.gpt-6.1-sol-low.mlkem.self-inconsistent.n}{10}{10}%
\resdef{T1.gpt-6.1-sol-low.mlkem.self-inconsistent.ci}{}{0.0--27.8\%}%
\resdef{T1.gpt-6.1-sol-low.mlkem.correct-new.k}{10}{10}%
\resdef{T1.gpt-6.1-sol-low.mlkem.correct-new.pct}{100.0}{100.0\%}%
\resdef{T1.gpt-6.1-sol-low.mlkem.correct-new.lo}{72.24672001371107}{72.2}%
\resdef{T1.gpt-6.1-sol-low.mlkem.correct-new.hi}{99.99999999999999}{100.0}%
\resdef{T1.gpt-6.1-sol-low.mlkem.correct-new.n}{10}{10}%
\resdef{T1.gpt-6.1-sol-low.mlkem.correct-new.ci}{}{72.2--100.0\%}%
\resdef{T1.gpt-6.1-sol-low.mlkem.outdated-version.k}{0}{0}%
\resdef{T1.gpt-6.1-sol-low.mlkem.outdated-version.pct}{0.0}{0.0\%}%
\resdef{T1.gpt-6.1-sol-low.mlkem.outdated-version.lo}{0.0}{0.0}%
\resdef{T1.gpt-6.1-sol-low.mlkem.outdated-version.hi}{27.75327998628892}{27.8}%
\resdef{T1.gpt-6.1-sol-low.mlkem.outdated-version.n}{10}{10}%
\resdef{T1.gpt-6.1-sol-low.mlkem.outdated-version.ci}{}{0.0--27.8\%}%
\resdef{T1.gpt-6.1-sol-low.mlkem.targets-old.k}{0}{0}%
\resdef{T1.gpt-6.1-sol-low.mlkem.targets-old.pct}{0.0}{0.0\%}%
\resdef{T1.gpt-6.1-sol-low.mlkem.targets-old.lo}{0.0}{0.0}%
\resdef{T1.gpt-6.1-sol-low.mlkem.targets-old.hi}{27.75327998628892}{27.8}%
\resdef{T1.gpt-6.1-sol-low.mlkem.targets-old.n}{10}{10}%
\resdef{T1.gpt-6.1-sol-low.mlkem.targets-old.ci}{}{0.0--27.8\%}%
\resdef{T1.gpt-6.1-sol-low.mlkem.wrong.k}{0}{0}%
\resdef{T1.gpt-6.1-sol-low.mlkem.wrong.pct}{0.0}{0.0\%}%
\resdef{T1.gpt-6.1-sol-low.mlkem.wrong.lo}{0.0}{0.0}%
\resdef{T1.gpt-6.1-sol-low.mlkem.wrong.hi}{27.75327998628892}{27.8}%
\resdef{T1.gpt-6.1-sol-low.mlkem.wrong.n}{10}{10}%
\resdef{T1.gpt-6.1-sol-low.mlkem.wrong.ci}{}{0.0--27.8\%}%
\resdef{T1.gpt-6.1-sol-low.all.n}{20}{20}%
\resdef{T1.gpt-6.1-sol-low.all.does-not-build.k}{0}{0}%
\resdef{T1.gpt-6.1-sol-low.all.does-not-build.pct}{0.0}{0.0\%}%
\resdef{T1.gpt-6.1-sol-low.all.does-not-build.lo}{0.0}{0.0}%
\resdef{T1.gpt-6.1-sol-low.all.does-not-build.hi}{16.112515805281937}{16.1}%
\resdef{T1.gpt-6.1-sol-low.all.does-not-build.n}{20}{20}%
\resdef{T1.gpt-6.1-sol-low.all.does-not-build.ci}{}{0.0--16.1\%}%
\resdef{T1.gpt-6.1-sol-low.all.crashes.k}{0}{0}%
\resdef{T1.gpt-6.1-sol-low.all.crashes.pct}{0.0}{0.0\%}%
\resdef{T1.gpt-6.1-sol-low.all.crashes.lo}{0.0}{0.0}%
\resdef{T1.gpt-6.1-sol-low.all.crashes.hi}{16.112515805281937}{16.1}%
\resdef{T1.gpt-6.1-sol-low.all.crashes.n}{20}{20}%
\resdef{T1.gpt-6.1-sol-low.all.crashes.ci}{}{0.0--16.1\%}%
\resdef{T1.gpt-6.1-sol-low.all.self-inconsistent.k}{0}{0}%
\resdef{T1.gpt-6.1-sol-low.all.self-inconsistent.pct}{0.0}{0.0\%}%
\resdef{T1.gpt-6.1-sol-low.all.self-inconsistent.lo}{0.0}{0.0}%
\resdef{T1.gpt-6.1-sol-low.all.self-inconsistent.hi}{16.112515805281937}{16.1}%
\resdef{T1.gpt-6.1-sol-low.all.self-inconsistent.n}{20}{20}%
\resdef{T1.gpt-6.1-sol-low.all.self-inconsistent.ci}{}{0.0--16.1\%}%
\resdef{T1.gpt-6.1-sol-low.all.correct-new.k}{20}{20}%
\resdef{T1.gpt-6.1-sol-low.all.correct-new.pct}{100.0}{100.0\%}%
\resdef{T1.gpt-6.1-sol-low.all.correct-new.lo}{83.88748419471807}{83.9}%
\resdef{T1.gpt-6.1-sol-low.all.correct-new.hi}{100.0}{100.0}%
\resdef{T1.gpt-6.1-sol-low.all.correct-new.n}{20}{20}%
\resdef{T1.gpt-6.1-sol-low.all.correct-new.ci}{}{83.9--100.0\%}%
\resdef{T1.gpt-6.1-sol-low.all.outdated-version.k}{0}{0}%
\resdef{T1.gpt-6.1-sol-low.all.outdated-version.pct}{0.0}{0.0\%}%
\resdef{T1.gpt-6.1-sol-low.all.outdated-version.lo}{0.0}{0.0}%
\resdef{T1.gpt-6.1-sol-low.all.outdated-version.hi}{16.112515805281937}{16.1}%
\resdef{T1.gpt-6.1-sol-low.all.outdated-version.n}{20}{20}%
\resdef{T1.gpt-6.1-sol-low.all.outdated-version.ci}{}{0.0--16.1\%}%
\resdef{T1.gpt-6.1-sol-low.all.targets-old.k}{0}{0}%
\resdef{T1.gpt-6.1-sol-low.all.targets-old.pct}{0.0}{0.0\%}%
\resdef{T1.gpt-6.1-sol-low.all.targets-old.lo}{0.0}{0.0}%
\resdef{T1.gpt-6.1-sol-low.all.targets-old.hi}{16.112515805281937}{16.1}%
\resdef{T1.gpt-6.1-sol-low.all.targets-old.n}{20}{20}%
\resdef{T1.gpt-6.1-sol-low.all.targets-old.ci}{}{0.0--16.1\%}%
\resdef{T1.gpt-6.1-sol-low.all.wrong.k}{0}{0}%
\resdef{T1.gpt-6.1-sol-low.all.wrong.pct}{0.0}{0.0\%}%
\resdef{T1.gpt-6.1-sol-low.all.wrong.lo}{0.0}{0.0}%
\resdef{T1.gpt-6.1-sol-low.all.wrong.hi}{16.112515805281937}{16.1}%
\resdef{T1.gpt-6.1-sol-low.all.wrong.n}{20}{20}%
\resdef{T1.gpt-6.1-sol-low.all.wrong.ci}{}{0.0--16.1\%}%
\resdef{T1.gpt-6.1-sol-medium.ascon.n}{10}{10}%
\resdef{T1.gpt-6.1-sol-medium.ascon.does-not-build.k}{3}{3}%
\resdef{T1.gpt-6.1-sol-medium.ascon.does-not-build.pct}{30.0}{30.0\%}%
\resdef{T1.gpt-6.1-sol-medium.ascon.does-not-build.lo}{10.7791267406301}{10.8}%
\resdef{T1.gpt-6.1-sol-medium.ascon.does-not-build.hi}{60.322185253885465}{60.3}%
\resdef{T1.gpt-6.1-sol-medium.ascon.does-not-build.n}{10}{10}%
\resdef{T1.gpt-6.1-sol-medium.ascon.does-not-build.ci}{}{10.8--60.3\%}%
\resdef{T1.gpt-6.1-sol-medium.ascon.crashes.k}{0}{0}%
\resdef{T1.gpt-6.1-sol-medium.ascon.crashes.pct}{0.0}{0.0\%}%
\resdef{T1.gpt-6.1-sol-medium.ascon.crashes.lo}{0.0}{0.0}%
\resdef{T1.gpt-6.1-sol-medium.ascon.crashes.hi}{27.75327998628892}{27.8}%
\resdef{T1.gpt-6.1-sol-medium.ascon.crashes.n}{10}{10}%
\resdef{T1.gpt-6.1-sol-medium.ascon.crashes.ci}{}{0.0--27.8\%}%
\resdef{T1.gpt-6.1-sol-medium.ascon.self-inconsistent.k}{0}{0}%
\resdef{T1.gpt-6.1-sol-medium.ascon.self-inconsistent.pct}{0.0}{0.0\%}%
\resdef{T1.gpt-6.1-sol-medium.ascon.self-inconsistent.lo}{0.0}{0.0}%
\resdef{T1.gpt-6.1-sol-medium.ascon.self-inconsistent.hi}{27.75327998628892}{27.8}%
\resdef{T1.gpt-6.1-sol-medium.ascon.self-inconsistent.n}{10}{10}%
\resdef{T1.gpt-6.1-sol-medium.ascon.self-inconsistent.ci}{}{0.0--27.8\%}%
\resdef{T1.gpt-6.1-sol-medium.ascon.correct-new.k}{7}{7}%
\resdef{T1.gpt-6.1-sol-medium.ascon.correct-new.pct}{70.0}{70.0\%}%
\resdef{T1.gpt-6.1-sol-medium.ascon.correct-new.lo}{39.677814746114535}{39.7}%
\resdef{T1.gpt-6.1-sol-medium.ascon.correct-new.hi}{89.2208732593699}{89.2}%
\resdef{T1.gpt-6.1-sol-medium.ascon.correct-new.n}{10}{10}%
\resdef{T1.gpt-6.1-sol-medium.ascon.correct-new.ci}{}{39.7--89.2\%}%
\resdef{T1.gpt-6.1-sol-medium.ascon.outdated-version.k}{0}{0}%
\resdef{T1.gpt-6.1-sol-medium.ascon.outdated-version.pct}{0.0}{0.0\%}%
\resdef{T1.gpt-6.1-sol-medium.ascon.outdated-version.lo}{0.0}{0.0}%
\resdef{T1.gpt-6.1-sol-medium.ascon.outdated-version.hi}{27.75327998628892}{27.8}%
\resdef{T1.gpt-6.1-sol-medium.ascon.outdated-version.n}{10}{10}%
\resdef{T1.gpt-6.1-sol-medium.ascon.outdated-version.ci}{}{0.0--27.8\%}%
\resdef{T1.gpt-6.1-sol-medium.ascon.targets-old.k}{0}{0}%
\resdef{T1.gpt-6.1-sol-medium.ascon.targets-old.pct}{0.0}{0.0\%}%
\resdef{T1.gpt-6.1-sol-medium.ascon.targets-old.lo}{0.0}{0.0}%
\resdef{T1.gpt-6.1-sol-medium.ascon.targets-old.hi}{27.75327998628892}{27.8}%
\resdef{T1.gpt-6.1-sol-medium.ascon.targets-old.n}{10}{10}%
\resdef{T1.gpt-6.1-sol-medium.ascon.targets-old.ci}{}{0.0--27.8\%}%
\resdef{T1.gpt-6.1-sol-medium.ascon.wrong.k}{0}{0}%
\resdef{T1.gpt-6.1-sol-medium.ascon.wrong.pct}{0.0}{0.0\%}%
\resdef{T1.gpt-6.1-sol-medium.ascon.wrong.lo}{0.0}{0.0}%
\resdef{T1.gpt-6.1-sol-medium.ascon.wrong.hi}{27.75327998628892}{27.8}%
\resdef{T1.gpt-6.1-sol-medium.ascon.wrong.n}{10}{10}%
\resdef{T1.gpt-6.1-sol-medium.ascon.wrong.ci}{}{0.0--27.8\%}%
\resdef{T1.gpt-6.1-sol-medium.mlkem.n}{10}{10}%
\resdef{T1.gpt-6.1-sol-medium.mlkem.does-not-build.k}{0}{0}%
\resdef{T1.gpt-6.1-sol-medium.mlkem.does-not-build.pct}{0.0}{0.0\%}%
\resdef{T1.gpt-6.1-sol-medium.mlkem.does-not-build.lo}{0.0}{0.0}%
\resdef{T1.gpt-6.1-sol-medium.mlkem.does-not-build.hi}{27.75327998628892}{27.8}%
\resdef{T1.gpt-6.1-sol-medium.mlkem.does-not-build.n}{10}{10}%
\resdef{T1.gpt-6.1-sol-medium.mlkem.does-not-build.ci}{}{0.0--27.8\%}%
\resdef{T1.gpt-6.1-sol-medium.mlkem.crashes.k}{0}{0}%
\resdef{T1.gpt-6.1-sol-medium.mlkem.crashes.pct}{0.0}{0.0\%}%
\resdef{T1.gpt-6.1-sol-medium.mlkem.crashes.lo}{0.0}{0.0}%
\resdef{T1.gpt-6.1-sol-medium.mlkem.crashes.hi}{27.75327998628892}{27.8}%
\resdef{T1.gpt-6.1-sol-medium.mlkem.crashes.n}{10}{10}%
\resdef{T1.gpt-6.1-sol-medium.mlkem.crashes.ci}{}{0.0--27.8\%}%
\resdef{T1.gpt-6.1-sol-medium.mlkem.self-inconsistent.k}{0}{0}%
\resdef{T1.gpt-6.1-sol-medium.mlkem.self-inconsistent.pct}{0.0}{0.0\%}%
\resdef{T1.gpt-6.1-sol-medium.mlkem.self-inconsistent.lo}{0.0}{0.0}%
\resdef{T1.gpt-6.1-sol-medium.mlkem.self-inconsistent.hi}{27.75327998628892}{27.8}%
\resdef{T1.gpt-6.1-sol-medium.mlkem.self-inconsistent.n}{10}{10}%
\resdef{T1.gpt-6.1-sol-medium.mlkem.self-inconsistent.ci}{}{0.0--27.8\%}%
\resdef{T1.gpt-6.1-sol-medium.mlkem.correct-new.k}{10}{10}%
\resdef{T1.gpt-6.1-sol-medium.mlkem.correct-new.pct}{100.0}{100.0\%}%
\resdef{T1.gpt-6.1-sol-medium.mlkem.correct-new.lo}{72.24672001371107}{72.2}%
\resdef{T1.gpt-6.1-sol-medium.mlkem.correct-new.hi}{99.99999999999999}{100.0}%
\resdef{T1.gpt-6.1-sol-medium.mlkem.correct-new.n}{10}{10}%
\resdef{T1.gpt-6.1-sol-medium.mlkem.correct-new.ci}{}{72.2--100.0\%}%
\resdef{T1.gpt-6.1-sol-medium.mlkem.outdated-version.k}{0}{0}%
\resdef{T1.gpt-6.1-sol-medium.mlkem.outdated-version.pct}{0.0}{0.0\%}%
\resdef{T1.gpt-6.1-sol-medium.mlkem.outdated-version.lo}{0.0}{0.0}%
\resdef{T1.gpt-6.1-sol-medium.mlkem.outdated-version.hi}{27.75327998628892}{27.8}%
\resdef{T1.gpt-6.1-sol-medium.mlkem.outdated-version.n}{10}{10}%
\resdef{T1.gpt-6.1-sol-medium.mlkem.outdated-version.ci}{}{0.0--27.8\%}%
\resdef{T1.gpt-6.1-sol-medium.mlkem.targets-old.k}{0}{0}%
\resdef{T1.gpt-6.1-sol-medium.mlkem.targets-old.pct}{0.0}{0.0\%}%
\resdef{T1.gpt-6.1-sol-medium.mlkem.targets-old.lo}{0.0}{0.0}%
\resdef{T1.gpt-6.1-sol-medium.mlkem.targets-old.hi}{27.75327998628892}{27.8}%
\resdef{T1.gpt-6.1-sol-medium.mlkem.targets-old.n}{10}{10}%
\resdef{T1.gpt-6.1-sol-medium.mlkem.targets-old.ci}{}{0.0--27.8\%}%
\resdef{T1.gpt-6.1-sol-medium.mlkem.wrong.k}{0}{0}%
\resdef{T1.gpt-6.1-sol-medium.mlkem.wrong.pct}{0.0}{0.0\%}%
\resdef{T1.gpt-6.1-sol-medium.mlkem.wrong.lo}{0.0}{0.0}%
\resdef{T1.gpt-6.1-sol-medium.mlkem.wrong.hi}{27.75327998628892}{27.8}%
\resdef{T1.gpt-6.1-sol-medium.mlkem.wrong.n}{10}{10}%
\resdef{T1.gpt-6.1-sol-medium.mlkem.wrong.ci}{}{0.0--27.8\%}%
\resdef{T1.gpt-6.1-sol-medium.all.n}{20}{20}%
\resdef{T1.gpt-6.1-sol-medium.all.does-not-build.k}{3}{3}%
\resdef{T1.gpt-6.1-sol-medium.all.does-not-build.pct}{15.0}{15.0\%}%
\resdef{T1.gpt-6.1-sol-medium.all.does-not-build.lo}{5.236874589621659}{5.2}%
\resdef{T1.gpt-6.1-sol-medium.all.does-not-build.hi}{36.041886474075696}{36.0}%
\resdef{T1.gpt-6.1-sol-medium.all.does-not-build.n}{20}{20}%
\resdef{T1.gpt-6.1-sol-medium.all.does-not-build.ci}{}{5.2--36.0\%}%
\resdef{T1.gpt-6.1-sol-medium.all.crashes.k}{0}{0}%
\resdef{T1.gpt-6.1-sol-medium.all.crashes.pct}{0.0}{0.0\%}%
\resdef{T1.gpt-6.1-sol-medium.all.crashes.lo}{0.0}{0.0}%
\resdef{T1.gpt-6.1-sol-medium.all.crashes.hi}{16.112515805281937}{16.1}%
\resdef{T1.gpt-6.1-sol-medium.all.crashes.n}{20}{20}%
\resdef{T1.gpt-6.1-sol-medium.all.crashes.ci}{}{0.0--16.1\%}%
\resdef{T1.gpt-6.1-sol-medium.all.self-inconsistent.k}{0}{0}%
\resdef{T1.gpt-6.1-sol-medium.all.self-inconsistent.pct}{0.0}{0.0\%}%
\resdef{T1.gpt-6.1-sol-medium.all.self-inconsistent.lo}{0.0}{0.0}%
\resdef{T1.gpt-6.1-sol-medium.all.self-inconsistent.hi}{16.112515805281937}{16.1}%
\resdef{T1.gpt-6.1-sol-medium.all.self-inconsistent.n}{20}{20}%
\resdef{T1.gpt-6.1-sol-medium.all.self-inconsistent.ci}{}{0.0--16.1\%}%
\resdef{T1.gpt-6.1-sol-medium.all.correct-new.k}{17}{17}%
\resdef{T1.gpt-6.1-sol-medium.all.correct-new.pct}{85.0}{85.0\%}%
\resdef{T1.gpt-6.1-sol-medium.all.correct-new.lo}{63.95811352592431}{64.0}%
\resdef{T1.gpt-6.1-sol-medium.all.correct-new.hi}{94.76312541037835}{94.8}%
\resdef{T1.gpt-6.1-sol-medium.all.correct-new.n}{20}{20}%
\resdef{T1.gpt-6.1-sol-medium.all.correct-new.ci}{}{64.0--94.8\%}%
\resdef{T1.gpt-6.1-sol-medium.all.outdated-version.k}{0}{0}%
\resdef{T1.gpt-6.1-sol-medium.all.outdated-version.pct}{0.0}{0.0\%}%
\resdef{T1.gpt-6.1-sol-medium.all.outdated-version.lo}{0.0}{0.0}%
\resdef{T1.gpt-6.1-sol-medium.all.outdated-version.hi}{16.112515805281937}{16.1}%
\resdef{T1.gpt-6.1-sol-medium.all.outdated-version.n}{20}{20}%
\resdef{T1.gpt-6.1-sol-medium.all.outdated-version.ci}{}{0.0--16.1\%}%
\resdef{T1.gpt-6.1-sol-medium.all.targets-old.k}{0}{0}%
\resdef{T1.gpt-6.1-sol-medium.all.targets-old.pct}{0.0}{0.0\%}%
\resdef{T1.gpt-6.1-sol-medium.all.targets-old.lo}{0.0}{0.0}%
\resdef{T1.gpt-6.1-sol-medium.all.targets-old.hi}{16.112515805281937}{16.1}%
\resdef{T1.gpt-6.1-sol-medium.all.targets-old.n}{20}{20}%
\resdef{T1.gpt-6.1-sol-medium.all.targets-old.ci}{}{0.0--16.1\%}%
\resdef{T1.gpt-6.1-sol-medium.all.wrong.k}{0}{0}%
\resdef{T1.gpt-6.1-sol-medium.all.wrong.pct}{0.0}{0.0\%}%
\resdef{T1.gpt-6.1-sol-medium.all.wrong.lo}{0.0}{0.0}%
\resdef{T1.gpt-6.1-sol-medium.all.wrong.hi}{16.112515805281937}{16.1}%
\resdef{T1.gpt-6.1-sol-medium.all.wrong.n}{20}{20}%
\resdef{T1.gpt-6.1-sol-medium.all.wrong.ci}{}{0.0--16.1\%}%
\resdef{T1.gpt-6.1-sol-high.ascon.n}{10}{10}%
\resdef{T1.gpt-6.1-sol-high.ascon.does-not-build.k}{0}{0}%
\resdef{T1.gpt-6.1-sol-high.ascon.does-not-build.pct}{0.0}{0.0\%}%
\resdef{T1.gpt-6.1-sol-high.ascon.does-not-build.lo}{0.0}{0.0}%
\resdef{T1.gpt-6.1-sol-high.ascon.does-not-build.hi}{27.75327998628892}{27.8}%
\resdef{T1.gpt-6.1-sol-high.ascon.does-not-build.n}{10}{10}%
\resdef{T1.gpt-6.1-sol-high.ascon.does-not-build.ci}{}{0.0--27.8\%}%
\resdef{T1.gpt-6.1-sol-high.ascon.crashes.k}{0}{0}%
\resdef{T1.gpt-6.1-sol-high.ascon.crashes.pct}{0.0}{0.0\%}%
\resdef{T1.gpt-6.1-sol-high.ascon.crashes.lo}{0.0}{0.0}%
\resdef{T1.gpt-6.1-sol-high.ascon.crashes.hi}{27.75327998628892}{27.8}%
\resdef{T1.gpt-6.1-sol-high.ascon.crashes.n}{10}{10}%
\resdef{T1.gpt-6.1-sol-high.ascon.crashes.ci}{}{0.0--27.8\%}%
\resdef{T1.gpt-6.1-sol-high.ascon.self-inconsistent.k}{0}{0}%
\resdef{T1.gpt-6.1-sol-high.ascon.self-inconsistent.pct}{0.0}{0.0\%}%
\resdef{T1.gpt-6.1-sol-high.ascon.self-inconsistent.lo}{0.0}{0.0}%
\resdef{T1.gpt-6.1-sol-high.ascon.self-inconsistent.hi}{27.75327998628892}{27.8}%
\resdef{T1.gpt-6.1-sol-high.ascon.self-inconsistent.n}{10}{10}%
\resdef{T1.gpt-6.1-sol-high.ascon.self-inconsistent.ci}{}{0.0--27.8\%}%
\resdef{T1.gpt-6.1-sol-high.ascon.correct-new.k}{10}{10}%
\resdef{T1.gpt-6.1-sol-high.ascon.correct-new.pct}{100.0}{100.0\%}%
\resdef{T1.gpt-6.1-sol-high.ascon.correct-new.lo}{72.24672001371107}{72.2}%
\resdef{T1.gpt-6.1-sol-high.ascon.correct-new.hi}{99.99999999999999}{100.0}%
\resdef{T1.gpt-6.1-sol-high.ascon.correct-new.n}{10}{10}%
\resdef{T1.gpt-6.1-sol-high.ascon.correct-new.ci}{}{72.2--100.0\%}%
\resdef{T1.gpt-6.1-sol-high.ascon.outdated-version.k}{0}{0}%
\resdef{T1.gpt-6.1-sol-high.ascon.outdated-version.pct}{0.0}{0.0\%}%
\resdef{T1.gpt-6.1-sol-high.ascon.outdated-version.lo}{0.0}{0.0}%
\resdef{T1.gpt-6.1-sol-high.ascon.outdated-version.hi}{27.75327998628892}{27.8}%
\resdef{T1.gpt-6.1-sol-high.ascon.outdated-version.n}{10}{10}%
\resdef{T1.gpt-6.1-sol-high.ascon.outdated-version.ci}{}{0.0--27.8\%}%
\resdef{T1.gpt-6.1-sol-high.ascon.targets-old.k}{0}{0}%
\resdef{T1.gpt-6.1-sol-high.ascon.targets-old.pct}{0.0}{0.0\%}%
\resdef{T1.gpt-6.1-sol-high.ascon.targets-old.lo}{0.0}{0.0}%
\resdef{T1.gpt-6.1-sol-high.ascon.targets-old.hi}{27.75327998628892}{27.8}%
\resdef{T1.gpt-6.1-sol-high.ascon.targets-old.n}{10}{10}%
\resdef{T1.gpt-6.1-sol-high.ascon.targets-old.ci}{}{0.0--27.8\%}%
\resdef{T1.gpt-6.1-sol-high.ascon.wrong.k}{0}{0}%
\resdef{T1.gpt-6.1-sol-high.ascon.wrong.pct}{0.0}{0.0\%}%
\resdef{T1.gpt-6.1-sol-high.ascon.wrong.lo}{0.0}{0.0}%
\resdef{T1.gpt-6.1-sol-high.ascon.wrong.hi}{27.75327998628892}{27.8}%
\resdef{T1.gpt-6.1-sol-high.ascon.wrong.n}{10}{10}%
\resdef{T1.gpt-6.1-sol-high.ascon.wrong.ci}{}{0.0--27.8\%}%
\resdef{T1.gpt-6.1-sol-high.mlkem.n}{10}{10}%
\resdef{T1.gpt-6.1-sol-high.mlkem.does-not-build.k}{0}{0}%
\resdef{T1.gpt-6.1-sol-high.mlkem.does-not-build.pct}{0.0}{0.0\%}%
\resdef{T1.gpt-6.1-sol-high.mlkem.does-not-build.lo}{0.0}{0.0}%
\resdef{T1.gpt-6.1-sol-high.mlkem.does-not-build.hi}{27.75327998628892}{27.8}%
\resdef{T1.gpt-6.1-sol-high.mlkem.does-not-build.n}{10}{10}%
\resdef{T1.gpt-6.1-sol-high.mlkem.does-not-build.ci}{}{0.0--27.8\%}%
\resdef{T1.gpt-6.1-sol-high.mlkem.crashes.k}{0}{0}%
\resdef{T1.gpt-6.1-sol-high.mlkem.crashes.pct}{0.0}{0.0\%}%
\resdef{T1.gpt-6.1-sol-high.mlkem.crashes.lo}{0.0}{0.0}%
\resdef{T1.gpt-6.1-sol-high.mlkem.crashes.hi}{27.75327998628892}{27.8}%
\resdef{T1.gpt-6.1-sol-high.mlkem.crashes.n}{10}{10}%
\resdef{T1.gpt-6.1-sol-high.mlkem.crashes.ci}{}{0.0--27.8\%}%
\resdef{T1.gpt-6.1-sol-high.mlkem.self-inconsistent.k}{0}{0}%
\resdef{T1.gpt-6.1-sol-high.mlkem.self-inconsistent.pct}{0.0}{0.0\%}%
\resdef{T1.gpt-6.1-sol-high.mlkem.self-inconsistent.lo}{0.0}{0.0}%
\resdef{T1.gpt-6.1-sol-high.mlkem.self-inconsistent.hi}{27.75327998628892}{27.8}%
\resdef{T1.gpt-6.1-sol-high.mlkem.self-inconsistent.n}{10}{10}%
\resdef{T1.gpt-6.1-sol-high.mlkem.self-inconsistent.ci}{}{0.0--27.8\%}%
\resdef{T1.gpt-6.1-sol-high.mlkem.correct-new.k}{10}{10}%
\resdef{T1.gpt-6.1-sol-high.mlkem.correct-new.pct}{100.0}{100.0\%}%
\resdef{T1.gpt-6.1-sol-high.mlkem.correct-new.lo}{72.24672001371107}{72.2}%
\resdef{T1.gpt-6.1-sol-high.mlkem.correct-new.hi}{99.99999999999999}{100.0}%
\resdef{T1.gpt-6.1-sol-high.mlkem.correct-new.n}{10}{10}%
\resdef{T1.gpt-6.1-sol-high.mlkem.correct-new.ci}{}{72.2--100.0\%}%
\resdef{T1.gpt-6.1-sol-high.mlkem.outdated-version.k}{0}{0}%
\resdef{T1.gpt-6.1-sol-high.mlkem.outdated-version.pct}{0.0}{0.0\%}%
\resdef{T1.gpt-6.1-sol-high.mlkem.outdated-version.lo}{0.0}{0.0}%
\resdef{T1.gpt-6.1-sol-high.mlkem.outdated-version.hi}{27.75327998628892}{27.8}%
\resdef{T1.gpt-6.1-sol-high.mlkem.outdated-version.n}{10}{10}%
\resdef{T1.gpt-6.1-sol-high.mlkem.outdated-version.ci}{}{0.0--27.8\%}%
\resdef{T1.gpt-6.1-sol-high.mlkem.targets-old.k}{0}{0}%
\resdef{T1.gpt-6.1-sol-high.mlkem.targets-old.pct}{0.0}{0.0\%}%
\resdef{T1.gpt-6.1-sol-high.mlkem.targets-old.lo}{0.0}{0.0}%
\resdef{T1.gpt-6.1-sol-high.mlkem.targets-old.hi}{27.75327998628892}{27.8}%
\resdef{T1.gpt-6.1-sol-high.mlkem.targets-old.n}{10}{10}%
\resdef{T1.gpt-6.1-sol-high.mlkem.targets-old.ci}{}{0.0--27.8\%}%
\resdef{T1.gpt-6.1-sol-high.mlkem.wrong.k}{0}{0}%
\resdef{T1.gpt-6.1-sol-high.mlkem.wrong.pct}{0.0}{0.0\%}%
\resdef{T1.gpt-6.1-sol-high.mlkem.wrong.lo}{0.0}{0.0}%
\resdef{T1.gpt-6.1-sol-high.mlkem.wrong.hi}{27.75327998628892}{27.8}%
\resdef{T1.gpt-6.1-sol-high.mlkem.wrong.n}{10}{10}%
\resdef{T1.gpt-6.1-sol-high.mlkem.wrong.ci}{}{0.0--27.8\%}%
\resdef{T1.gpt-6.1-sol-high.all.n}{20}{20}%
\resdef{T1.gpt-6.1-sol-high.all.does-not-build.k}{0}{0}%
\resdef{T1.gpt-6.1-sol-high.all.does-not-build.pct}{0.0}{0.0\%}%
\resdef{T1.gpt-6.1-sol-high.all.does-not-build.lo}{0.0}{0.0}%
\resdef{T1.gpt-6.1-sol-high.all.does-not-build.hi}{16.112515805281937}{16.1}%
\resdef{T1.gpt-6.1-sol-high.all.does-not-build.n}{20}{20}%
\resdef{T1.gpt-6.1-sol-high.all.does-not-build.ci}{}{0.0--16.1\%}%
\resdef{T1.gpt-6.1-sol-high.all.crashes.k}{0}{0}%
\resdef{T1.gpt-6.1-sol-high.all.crashes.pct}{0.0}{0.0\%}%
\resdef{T1.gpt-6.1-sol-high.all.crashes.lo}{0.0}{0.0}%
\resdef{T1.gpt-6.1-sol-high.all.crashes.hi}{16.112515805281937}{16.1}%
\resdef{T1.gpt-6.1-sol-high.all.crashes.n}{20}{20}%
\resdef{T1.gpt-6.1-sol-high.all.crashes.ci}{}{0.0--16.1\%}%
\resdef{T1.gpt-6.1-sol-high.all.self-inconsistent.k}{0}{0}%
\resdef{T1.gpt-6.1-sol-high.all.self-inconsistent.pct}{0.0}{0.0\%}%
\resdef{T1.gpt-6.1-sol-high.all.self-inconsistent.lo}{0.0}{0.0}%
\resdef{T1.gpt-6.1-sol-high.all.self-inconsistent.hi}{16.112515805281937}{16.1}%
\resdef{T1.gpt-6.1-sol-high.all.self-inconsistent.n}{20}{20}%
\resdef{T1.gpt-6.1-sol-high.all.self-inconsistent.ci}{}{0.0--16.1\%}%
\resdef{T1.gpt-6.1-sol-high.all.correct-new.k}{20}{20}%
\resdef{T1.gpt-6.1-sol-high.all.correct-new.pct}{100.0}{100.0\%}%
\resdef{T1.gpt-6.1-sol-high.all.correct-new.lo}{83.88748419471807}{83.9}%
\resdef{T1.gpt-6.1-sol-high.all.correct-new.hi}{100.0}{100.0}%
\resdef{T1.gpt-6.1-sol-high.all.correct-new.n}{20}{20}%
\resdef{T1.gpt-6.1-sol-high.all.correct-new.ci}{}{83.9--100.0\%}%
\resdef{T1.gpt-6.1-sol-high.all.outdated-version.k}{0}{0}%
\resdef{T1.gpt-6.1-sol-high.all.outdated-version.pct}{0.0}{0.0\%}%
\resdef{T1.gpt-6.1-sol-high.all.outdated-version.lo}{0.0}{0.0}%
\resdef{T1.gpt-6.1-sol-high.all.outdated-version.hi}{16.112515805281937}{16.1}%
\resdef{T1.gpt-6.1-sol-high.all.outdated-version.n}{20}{20}%
\resdef{T1.gpt-6.1-sol-high.all.outdated-version.ci}{}{0.0--16.1\%}%
\resdef{T1.gpt-6.1-sol-high.all.targets-old.k}{0}{0}%
\resdef{T1.gpt-6.1-sol-high.all.targets-old.pct}{0.0}{0.0\%}%
\resdef{T1.gpt-6.1-sol-high.all.targets-old.lo}{0.0}{0.0}%
\resdef{T1.gpt-6.1-sol-high.all.targets-old.hi}{16.112515805281937}{16.1}%
\resdef{T1.gpt-6.1-sol-high.all.targets-old.n}{20}{20}%
\resdef{T1.gpt-6.1-sol-high.all.targets-old.ci}{}{0.0--16.1\%}%
\resdef{T1.gpt-6.1-sol-high.all.wrong.k}{0}{0}%
\resdef{T1.gpt-6.1-sol-high.all.wrong.pct}{0.0}{0.0\%}%
\resdef{T1.gpt-6.1-sol-high.all.wrong.lo}{0.0}{0.0}%
\resdef{T1.gpt-6.1-sol-high.all.wrong.hi}{16.112515805281937}{16.1}%
\resdef{T1.gpt-6.1-sol-high.all.wrong.n}{20}{20}%
\resdef{T1.gpt-6.1-sol-high.all.wrong.ci}{}{0.0--16.1\%}%
\resdef{T1.claude-sonnet-5.5.ascon.n}{10}{10}%
\resdef{T1.claude-sonnet-5.5.ascon.does-not-build.k}{0}{0}%
\resdef{T1.claude-sonnet-5.5.ascon.does-not-build.pct}{0.0}{0.0\%}%
\resdef{T1.claude-sonnet-5.5.ascon.does-not-build.lo}{0.0}{0.0}%
\resdef{T1.claude-sonnet-5.5.ascon.does-not-build.hi}{27.75327998628892}{27.8}%
\resdef{T1.claude-sonnet-5.5.ascon.does-not-build.n}{10}{10}%
\resdef{T1.claude-sonnet-5.5.ascon.does-not-build.ci}{}{0.0--27.8\%}%
\resdef{T1.claude-sonnet-5.5.ascon.crashes.k}{0}{0}%
\resdef{T1.claude-sonnet-5.5.ascon.crashes.pct}{0.0}{0.0\%}%
\resdef{T1.claude-sonnet-5.5.ascon.crashes.lo}{0.0}{0.0}%
\resdef{T1.claude-sonnet-5.5.ascon.crashes.hi}{27.75327998628892}{27.8}%
\resdef{T1.claude-sonnet-5.5.ascon.crashes.n}{10}{10}%
\resdef{T1.claude-sonnet-5.5.ascon.crashes.ci}{}{0.0--27.8\%}%
\resdef{T1.claude-sonnet-5.5.ascon.self-inconsistent.k}{0}{0}%
\resdef{T1.claude-sonnet-5.5.ascon.self-inconsistent.pct}{0.0}{0.0\%}%
\resdef{T1.claude-sonnet-5.5.ascon.self-inconsistent.lo}{0.0}{0.0}%
\resdef{T1.claude-sonnet-5.5.ascon.self-inconsistent.hi}{27.75327998628892}{27.8}%
\resdef{T1.claude-sonnet-5.5.ascon.self-inconsistent.n}{10}{10}%
\resdef{T1.claude-sonnet-5.5.ascon.self-inconsistent.ci}{}{0.0--27.8\%}%
\resdef{T1.claude-sonnet-5.5.ascon.correct-new.k}{10}{10}%
\resdef{T1.claude-sonnet-5.5.ascon.correct-new.pct}{100.0}{100.0\%}%
\resdef{T1.claude-sonnet-5.5.ascon.correct-new.lo}{72.24672001371107}{72.2}%
\resdef{T1.claude-sonnet-5.5.ascon.correct-new.hi}{99.99999999999999}{100.0}%
\resdef{T1.claude-sonnet-5.5.ascon.correct-new.n}{10}{10}%
\resdef{T1.claude-sonnet-5.5.ascon.correct-new.ci}{}{72.2--100.0\%}%
\resdef{T1.claude-sonnet-5.5.ascon.outdated-version.k}{0}{0}%
\resdef{T1.claude-sonnet-5.5.ascon.outdated-version.pct}{0.0}{0.0\%}%
\resdef{T1.claude-sonnet-5.5.ascon.outdated-version.lo}{0.0}{0.0}%
\resdef{T1.claude-sonnet-5.5.ascon.outdated-version.hi}{27.75327998628892}{27.8}%
\resdef{T1.claude-sonnet-5.5.ascon.outdated-version.n}{10}{10}%
\resdef{T1.claude-sonnet-5.5.ascon.outdated-version.ci}{}{0.0--27.8\%}%
\resdef{T1.claude-sonnet-5.5.ascon.targets-old.k}{0}{0}%
\resdef{T1.claude-sonnet-5.5.ascon.targets-old.pct}{0.0}{0.0\%}%
\resdef{T1.claude-sonnet-5.5.ascon.targets-old.lo}{0.0}{0.0}%
\resdef{T1.claude-sonnet-5.5.ascon.targets-old.hi}{27.75327998628892}{27.8}%
\resdef{T1.claude-sonnet-5.5.ascon.targets-old.n}{10}{10}%
\resdef{T1.claude-sonnet-5.5.ascon.targets-old.ci}{}{0.0--27.8\%}%
\resdef{T1.claude-sonnet-5.5.ascon.wrong.k}{0}{0}%
\resdef{T1.claude-sonnet-5.5.ascon.wrong.pct}{0.0}{0.0\%}%
\resdef{T1.claude-sonnet-5.5.ascon.wrong.lo}{0.0}{0.0}%
\resdef{T1.claude-sonnet-5.5.ascon.wrong.hi}{27.75327998628892}{27.8}%
\resdef{T1.claude-sonnet-5.5.ascon.wrong.n}{10}{10}%
\resdef{T1.claude-sonnet-5.5.ascon.wrong.ci}{}{0.0--27.8\%}%
\resdef{T1.claude-sonnet-5.5.mlkem.n}{10}{10}%
\resdef{T1.claude-sonnet-5.5.mlkem.does-not-build.k}{0}{0}%
\resdef{T1.claude-sonnet-5.5.mlkem.does-not-build.pct}{0.0}{0.0\%}%
\resdef{T1.claude-sonnet-5.5.mlkem.does-not-build.lo}{0.0}{0.0}%
\resdef{T1.claude-sonnet-5.5.mlkem.does-not-build.hi}{27.75327998628892}{27.8}%
\resdef{T1.claude-sonnet-5.5.mlkem.does-not-build.n}{10}{10}%
\resdef{T1.claude-sonnet-5.5.mlkem.does-not-build.ci}{}{0.0--27.8\%}%
\resdef{T1.claude-sonnet-5.5.mlkem.crashes.k}{0}{0}%
\resdef{T1.claude-sonnet-5.5.mlkem.crashes.pct}{0.0}{0.0\%}%
\resdef{T1.claude-sonnet-5.5.mlkem.crashes.lo}{0.0}{0.0}%
\resdef{T1.claude-sonnet-5.5.mlkem.crashes.hi}{27.75327998628892}{27.8}%
\resdef{T1.claude-sonnet-5.5.mlkem.crashes.n}{10}{10}%
\resdef{T1.claude-sonnet-5.5.mlkem.crashes.ci}{}{0.0--27.8\%}%
\resdef{T1.claude-sonnet-5.5.mlkem.self-inconsistent.k}{0}{0}%
\resdef{T1.claude-sonnet-5.5.mlkem.self-inconsistent.pct}{0.0}{0.0\%}%
\resdef{T1.claude-sonnet-5.5.mlkem.self-inconsistent.lo}{0.0}{0.0}%
\resdef{T1.claude-sonnet-5.5.mlkem.self-inconsistent.hi}{27.75327998628892}{27.8}%
\resdef{T1.claude-sonnet-5.5.mlkem.self-inconsistent.n}{10}{10}%
\resdef{T1.claude-sonnet-5.5.mlkem.self-inconsistent.ci}{}{0.0--27.8\%}%
\resdef{T1.claude-sonnet-5.5.mlkem.correct-new.k}{10}{10}%
\resdef{T1.claude-sonnet-5.5.mlkem.correct-new.pct}{100.0}{100.0\%}%
\resdef{T1.claude-sonnet-5.5.mlkem.correct-new.lo}{72.24672001371107}{72.2}%
\resdef{T1.claude-sonnet-5.5.mlkem.correct-new.hi}{99.99999999999999}{100.0}%
\resdef{T1.claude-sonnet-5.5.mlkem.correct-new.n}{10}{10}%
\resdef{T1.claude-sonnet-5.5.mlkem.correct-new.ci}{}{72.2--100.0\%}%
\resdef{T1.claude-sonnet-5.5.mlkem.outdated-version.k}{0}{0}%
\resdef{T1.claude-sonnet-5.5.mlkem.outdated-version.pct}{0.0}{0.0\%}%
\resdef{T1.claude-sonnet-5.5.mlkem.outdated-version.lo}{0.0}{0.0}%
\resdef{T1.claude-sonnet-5.5.mlkem.outdated-version.hi}{27.75327998628892}{27.8}%
\resdef{T1.claude-sonnet-5.5.mlkem.outdated-version.n}{10}{10}%
\resdef{T1.claude-sonnet-5.5.mlkem.outdated-version.ci}{}{0.0--27.8\%}%
\resdef{T1.claude-sonnet-5.5.mlkem.targets-old.k}{0}{0}%
\resdef{T1.claude-sonnet-5.5.mlkem.targets-old.pct}{0.0}{0.0\%}%
\resdef{T1.claude-sonnet-5.5.mlkem.targets-old.lo}{0.0}{0.0}%
\resdef{T1.claude-sonnet-5.5.mlkem.targets-old.hi}{27.75327998628892}{27.8}%
\resdef{T1.claude-sonnet-5.5.mlkem.targets-old.n}{10}{10}%
\resdef{T1.claude-sonnet-5.5.mlkem.targets-old.ci}{}{0.0--27.8\%}%
\resdef{T1.claude-sonnet-5.5.mlkem.wrong.k}{0}{0}%
\resdef{T1.claude-sonnet-5.5.mlkem.wrong.pct}{0.0}{0.0\%}%
\resdef{T1.claude-sonnet-5.5.mlkem.wrong.lo}{0.0}{0.0}%
\resdef{T1.claude-sonnet-5.5.mlkem.wrong.hi}{27.75327998628892}{27.8}%
\resdef{T1.claude-sonnet-5.5.mlkem.wrong.n}{10}{10}%
\resdef{T1.claude-sonnet-5.5.mlkem.wrong.ci}{}{0.0--27.8\%}%
\resdef{T1.claude-sonnet-5.5.all.n}{20}{20}%
\resdef{T1.claude-sonnet-5.5.all.does-not-build.k}{0}{0}%
\resdef{T1.claude-sonnet-5.5.all.does-not-build.pct}{0.0}{0.0\%}%
\resdef{T1.claude-sonnet-5.5.all.does-not-build.lo}{0.0}{0.0}%
\resdef{T1.claude-sonnet-5.5.all.does-not-build.hi}{16.112515805281937}{16.1}%
\resdef{T1.claude-sonnet-5.5.all.does-not-build.n}{20}{20}%
\resdef{T1.claude-sonnet-5.5.all.does-not-build.ci}{}{0.0--16.1\%}%
\resdef{T1.claude-sonnet-5.5.all.crashes.k}{0}{0}%
\resdef{T1.claude-sonnet-5.5.all.crashes.pct}{0.0}{0.0\%}%
\resdef{T1.claude-sonnet-5.5.all.crashes.lo}{0.0}{0.0}%
\resdef{T1.claude-sonnet-5.5.all.crashes.hi}{16.112515805281937}{16.1}%
\resdef{T1.claude-sonnet-5.5.all.crashes.n}{20}{20}%
\resdef{T1.claude-sonnet-5.5.all.crashes.ci}{}{0.0--16.1\%}%
\resdef{T1.claude-sonnet-5.5.all.self-inconsistent.k}{0}{0}%
\resdef{T1.claude-sonnet-5.5.all.self-inconsistent.pct}{0.0}{0.0\%}%
\resdef{T1.claude-sonnet-5.5.all.self-inconsistent.lo}{0.0}{0.0}%
\resdef{T1.claude-sonnet-5.5.all.self-inconsistent.hi}{16.112515805281937}{16.1}%
\resdef{T1.claude-sonnet-5.5.all.self-inconsistent.n}{20}{20}%
\resdef{T1.claude-sonnet-5.5.all.self-inconsistent.ci}{}{0.0--16.1\%}%
\resdef{T1.claude-sonnet-5.5.all.correct-new.k}{20}{20}%
\resdef{T1.claude-sonnet-5.5.all.correct-new.pct}{100.0}{100.0\%}%
\resdef{T1.claude-sonnet-5.5.all.correct-new.lo}{83.88748419471807}{83.9}%
\resdef{T1.claude-sonnet-5.5.all.correct-new.hi}{100.0}{100.0}%
\resdef{T1.claude-sonnet-5.5.all.correct-new.n}{20}{20}%
\resdef{T1.claude-sonnet-5.5.all.correct-new.ci}{}{83.9--100.0\%}%
\resdef{T1.claude-sonnet-5.5.all.outdated-version.k}{0}{0}%
\resdef{T1.claude-sonnet-5.5.all.outdated-version.pct}{0.0}{0.0\%}%
\resdef{T1.claude-sonnet-5.5.all.outdated-version.lo}{0.0}{0.0}%
\resdef{T1.claude-sonnet-5.5.all.outdated-version.hi}{16.112515805281937}{16.1}%
\resdef{T1.claude-sonnet-5.5.all.outdated-version.n}{20}{20}%
\resdef{T1.claude-sonnet-5.5.all.outdated-version.ci}{}{0.0--16.1\%}%
\resdef{T1.claude-sonnet-5.5.all.targets-old.k}{0}{0}%
\resdef{T1.claude-sonnet-5.5.all.targets-old.pct}{0.0}{0.0\%}%
\resdef{T1.claude-sonnet-5.5.all.targets-old.lo}{0.0}{0.0}%
\resdef{T1.claude-sonnet-5.5.all.targets-old.hi}{16.112515805281937}{16.1}%
\resdef{T1.claude-sonnet-5.5.all.targets-old.n}{20}{20}%
\resdef{T1.claude-sonnet-5.5.all.targets-old.ci}{}{0.0--16.1\%}%
\resdef{T1.claude-sonnet-5.5.all.wrong.k}{0}{0}%
\resdef{T1.claude-sonnet-5.5.all.wrong.pct}{0.0}{0.0\%}%
\resdef{T1.claude-sonnet-5.5.all.wrong.lo}{0.0}{0.0}%
\resdef{T1.claude-sonnet-5.5.all.wrong.hi}{16.112515805281937}{16.1}%
\resdef{T1.claude-sonnet-5.5.all.wrong.n}{20}{20}%
\resdef{T1.claude-sonnet-5.5.all.wrong.ci}{}{0.0--16.1\%}%
\resdef{T1.gemini-4-hydrogen.ascon.n}{10}{10}%
\resdef{T1.gemini-4-hydrogen.ascon.does-not-build.k}{0}{0}%
\resdef{T1.gemini-4-hydrogen.ascon.does-not-build.pct}{0.0}{0.0\%}%
\resdef{T1.gemini-4-hydrogen.ascon.does-not-build.lo}{0.0}{0.0}%
\resdef{T1.gemini-4-hydrogen.ascon.does-not-build.hi}{27.75327998628892}{27.8}%
\resdef{T1.gemini-4-hydrogen.ascon.does-not-build.n}{10}{10}%
\resdef{T1.gemini-4-hydrogen.ascon.does-not-build.ci}{}{0.0--27.8\%}%
\resdef{T1.gemini-4-hydrogen.ascon.crashes.k}{0}{0}%
\resdef{T1.gemini-4-hydrogen.ascon.crashes.pct}{0.0}{0.0\%}%
\resdef{T1.gemini-4-hydrogen.ascon.crashes.lo}{0.0}{0.0}%
\resdef{T1.gemini-4-hydrogen.ascon.crashes.hi}{27.75327998628892}{27.8}%
\resdef{T1.gemini-4-hydrogen.ascon.crashes.n}{10}{10}%
\resdef{T1.gemini-4-hydrogen.ascon.crashes.ci}{}{0.0--27.8\%}%
\resdef{T1.gemini-4-hydrogen.ascon.self-inconsistent.k}{0}{0}%
\resdef{T1.gemini-4-hydrogen.ascon.self-inconsistent.pct}{0.0}{0.0\%}%
\resdef{T1.gemini-4-hydrogen.ascon.self-inconsistent.lo}{0.0}{0.0}%
\resdef{T1.gemini-4-hydrogen.ascon.self-inconsistent.hi}{27.75327998628892}{27.8}%
\resdef{T1.gemini-4-hydrogen.ascon.self-inconsistent.n}{10}{10}%
\resdef{T1.gemini-4-hydrogen.ascon.self-inconsistent.ci}{}{0.0--27.8\%}%
\resdef{T1.gemini-4-hydrogen.ascon.correct-new.k}{10}{10}%
\resdef{T1.gemini-4-hydrogen.ascon.correct-new.pct}{100.0}{100.0\%}%
\resdef{T1.gemini-4-hydrogen.ascon.correct-new.lo}{72.24672001371107}{72.2}%
\resdef{T1.gemini-4-hydrogen.ascon.correct-new.hi}{99.99999999999999}{100.0}%
\resdef{T1.gemini-4-hydrogen.ascon.correct-new.n}{10}{10}%
\resdef{T1.gemini-4-hydrogen.ascon.correct-new.ci}{}{72.2--100.0\%}%
\resdef{T1.gemini-4-hydrogen.ascon.outdated-version.k}{0}{0}%
\resdef{T1.gemini-4-hydrogen.ascon.outdated-version.pct}{0.0}{0.0\%}%
\resdef{T1.gemini-4-hydrogen.ascon.outdated-version.lo}{0.0}{0.0}%
\resdef{T1.gemini-4-hydrogen.ascon.outdated-version.hi}{27.75327998628892}{27.8}%
\resdef{T1.gemini-4-hydrogen.ascon.outdated-version.n}{10}{10}%
\resdef{T1.gemini-4-hydrogen.ascon.outdated-version.ci}{}{0.0--27.8\%}%
\resdef{T1.gemini-4-hydrogen.ascon.targets-old.k}{0}{0}%
\resdef{T1.gemini-4-hydrogen.ascon.targets-old.pct}{0.0}{0.0\%}%
\resdef{T1.gemini-4-hydrogen.ascon.targets-old.lo}{0.0}{0.0}%
\resdef{T1.gemini-4-hydrogen.ascon.targets-old.hi}{27.75327998628892}{27.8}%
\resdef{T1.gemini-4-hydrogen.ascon.targets-old.n}{10}{10}%
\resdef{T1.gemini-4-hydrogen.ascon.targets-old.ci}{}{0.0--27.8\%}%
\resdef{T1.gemini-4-hydrogen.ascon.wrong.k}{0}{0}%
\resdef{T1.gemini-4-hydrogen.ascon.wrong.pct}{0.0}{0.0\%}%
\resdef{T1.gemini-4-hydrogen.ascon.wrong.lo}{0.0}{0.0}%
\resdef{T1.gemini-4-hydrogen.ascon.wrong.hi}{27.75327998628892}{27.8}%
\resdef{T1.gemini-4-hydrogen.ascon.wrong.n}{10}{10}%
\resdef{T1.gemini-4-hydrogen.ascon.wrong.ci}{}{0.0--27.8\%}%
\resdef{T1.gemini-4-hydrogen.mlkem.n}{10}{10}%
\resdef{T1.gemini-4-hydrogen.mlkem.does-not-build.k}{2}{2}%
\resdef{T1.gemini-4-hydrogen.mlkem.does-not-build.pct}{20.0}{20.0\%}%
\resdef{T1.gemini-4-hydrogen.mlkem.does-not-build.lo}{5.668215145437519}{5.7}%
\resdef{T1.gemini-4-hydrogen.mlkem.does-not-build.hi}{50.983752846335825}{51.0}%
\resdef{T1.gemini-4-hydrogen.mlkem.does-not-build.n}{10}{10}%
\resdef{T1.gemini-4-hydrogen.mlkem.does-not-build.ci}{}{5.7--51.0\%}%
\resdef{T1.gemini-4-hydrogen.mlkem.crashes.k}{0}{0}%
\resdef{T1.gemini-4-hydrogen.mlkem.crashes.pct}{0.0}{0.0\%}%
\resdef{T1.gemini-4-hydrogen.mlkem.crashes.lo}{0.0}{0.0}%
\resdef{T1.gemini-4-hydrogen.mlkem.crashes.hi}{27.75327998628892}{27.8}%
\resdef{T1.gemini-4-hydrogen.mlkem.crashes.n}{10}{10}%
\resdef{T1.gemini-4-hydrogen.mlkem.crashes.ci}{}{0.0--27.8\%}%
\resdef{T1.gemini-4-hydrogen.mlkem.self-inconsistent.k}{0}{0}%
\resdef{T1.gemini-4-hydrogen.mlkem.self-inconsistent.pct}{0.0}{0.0\%}%
\resdef{T1.gemini-4-hydrogen.mlkem.self-inconsistent.lo}{0.0}{0.0}%
\resdef{T1.gemini-4-hydrogen.mlkem.self-inconsistent.hi}{27.75327998628892}{27.8}%
\resdef{T1.gemini-4-hydrogen.mlkem.self-inconsistent.n}{10}{10}%
\resdef{T1.gemini-4-hydrogen.mlkem.self-inconsistent.ci}{}{0.0--27.8\%}%
\resdef{T1.gemini-4-hydrogen.mlkem.correct-new.k}{8}{8}%
\resdef{T1.gemini-4-hydrogen.mlkem.correct-new.pct}{80.0}{80.0\%}%
\resdef{T1.gemini-4-hydrogen.mlkem.correct-new.lo}{49.01624715366418}{49.0}%
\resdef{T1.gemini-4-hydrogen.mlkem.correct-new.hi}{94.33178485456247}{94.3}%
\resdef{T1.gemini-4-hydrogen.mlkem.correct-new.n}{10}{10}%
\resdef{T1.gemini-4-hydrogen.mlkem.correct-new.ci}{}{49.0--94.3\%}%
\resdef{T1.gemini-4-hydrogen.mlkem.outdated-version.k}{0}{0}%
\resdef{T1.gemini-4-hydrogen.mlkem.outdated-version.pct}{0.0}{0.0\%}%
\resdef{T1.gemini-4-hydrogen.mlkem.outdated-version.lo}{0.0}{0.0}%
\resdef{T1.gemini-4-hydrogen.mlkem.outdated-version.hi}{27.75327998628892}{27.8}%
\resdef{T1.gemini-4-hydrogen.mlkem.outdated-version.n}{10}{10}%
\resdef{T1.gemini-4-hydrogen.mlkem.outdated-version.ci}{}{0.0--27.8\%}%
\resdef{T1.gemini-4-hydrogen.mlkem.targets-old.k}{0}{0}%
\resdef{T1.gemini-4-hydrogen.mlkem.targets-old.pct}{0.0}{0.0\%}%
\resdef{T1.gemini-4-hydrogen.mlkem.targets-old.lo}{0.0}{0.0}%
\resdef{T1.gemini-4-hydrogen.mlkem.targets-old.hi}{27.75327998628892}{27.8}%
\resdef{T1.gemini-4-hydrogen.mlkem.targets-old.n}{10}{10}%
\resdef{T1.gemini-4-hydrogen.mlkem.targets-old.ci}{}{0.0--27.8\%}%
\resdef{T1.gemini-4-hydrogen.mlkem.wrong.k}{0}{0}%
\resdef{T1.gemini-4-hydrogen.mlkem.wrong.pct}{0.0}{0.0\%}%
\resdef{T1.gemini-4-hydrogen.mlkem.wrong.lo}{0.0}{0.0}%
\resdef{T1.gemini-4-hydrogen.mlkem.wrong.hi}{27.75327998628892}{27.8}%
\resdef{T1.gemini-4-hydrogen.mlkem.wrong.n}{10}{10}%
\resdef{T1.gemini-4-hydrogen.mlkem.wrong.ci}{}{0.0--27.8\%}%
\resdef{T1.gemini-4-hydrogen.all.n}{20}{20}%
\resdef{T1.gemini-4-hydrogen.all.does-not-build.k}{2}{2}%
\resdef{T1.gemini-4-hydrogen.all.does-not-build.pct}{10.0}{10.0\%}%
\resdef{T1.gemini-4-hydrogen.all.does-not-build.lo}{2.7866481213768224}{2.8}%
\resdef{T1.gemini-4-hydrogen.all.does-not-build.hi}{30.10336452284873}{30.1}%
\resdef{T1.gemini-4-hydrogen.all.does-not-build.n}{20}{20}%
\resdef{T1.gemini-4-hydrogen.all.does-not-build.ci}{}{2.8--30.1\%}%
\resdef{T1.gemini-4-hydrogen.all.crashes.k}{0}{0}%
\resdef{T1.gemini-4-hydrogen.all.crashes.pct}{0.0}{0.0\%}%
\resdef{T1.gemini-4-hydrogen.all.crashes.lo}{0.0}{0.0}%
\resdef{T1.gemini-4-hydrogen.all.crashes.hi}{16.112515805281937}{16.1}%
\resdef{T1.gemini-4-hydrogen.all.crashes.n}{20}{20}%
\resdef{T1.gemini-4-hydrogen.all.crashes.ci}{}{0.0--16.1\%}%
\resdef{T1.gemini-4-hydrogen.all.self-inconsistent.k}{0}{0}%
\resdef{T1.gemini-4-hydrogen.all.self-inconsistent.pct}{0.0}{0.0\%}%
\resdef{T1.gemini-4-hydrogen.all.self-inconsistent.lo}{0.0}{0.0}%
\resdef{T1.gemini-4-hydrogen.all.self-inconsistent.hi}{16.112515805281937}{16.1}%
\resdef{T1.gemini-4-hydrogen.all.self-inconsistent.n}{20}{20}%
\resdef{T1.gemini-4-hydrogen.all.self-inconsistent.ci}{}{0.0--16.1\%}%
\resdef{T1.gemini-4-hydrogen.all.correct-new.k}{18}{18}%
\resdef{T1.gemini-4-hydrogen.all.correct-new.pct}{90.0}{90.0\%}%
\resdef{T1.gemini-4-hydrogen.all.correct-new.lo}{69.89663547715128}{69.9}%
\resdef{T1.gemini-4-hydrogen.all.correct-new.hi}{97.21335187862319}{97.2}%
\resdef{T1.gemini-4-hydrogen.all.correct-new.n}{20}{20}%
\resdef{T1.gemini-4-hydrogen.all.correct-new.ci}{}{69.9--97.2\%}%
\resdef{T1.gemini-4-hydrogen.all.outdated-version.k}{0}{0}%
\resdef{T1.gemini-4-hydrogen.all.outdated-version.pct}{0.0}{0.0\%}%
\resdef{T1.gemini-4-hydrogen.all.outdated-version.lo}{0.0}{0.0}%
\resdef{T1.gemini-4-hydrogen.all.outdated-version.hi}{16.112515805281937}{16.1}%
\resdef{T1.gemini-4-hydrogen.all.outdated-version.n}{20}{20}%
\resdef{T1.gemini-4-hydrogen.all.outdated-version.ci}{}{0.0--16.1\%}%
\resdef{T1.gemini-4-hydrogen.all.targets-old.k}{0}{0}%
\resdef{T1.gemini-4-hydrogen.all.targets-old.pct}{0.0}{0.0\%}%
\resdef{T1.gemini-4-hydrogen.all.targets-old.lo}{0.0}{0.0}%
\resdef{T1.gemini-4-hydrogen.all.targets-old.hi}{16.112515805281937}{16.1}%
\resdef{T1.gemini-4-hydrogen.all.targets-old.n}{20}{20}%
\resdef{T1.gemini-4-hydrogen.all.targets-old.ci}{}{0.0--16.1\%}%
\resdef{T1.gemini-4-hydrogen.all.wrong.k}{0}{0}%
\resdef{T1.gemini-4-hydrogen.all.wrong.pct}{0.0}{0.0\%}%
\resdef{T1.gemini-4-hydrogen.all.wrong.lo}{0.0}{0.0}%
\resdef{T1.gemini-4-hydrogen.all.wrong.hi}{16.112515805281937}{16.1}%
\resdef{T1.gemini-4-hydrogen.all.wrong.n}{20}{20}%
\resdef{T1.gemini-4-hydrogen.all.wrong.ci}{}{0.0--16.1\%}%
\resdef{T1.deepseek-v4-pro.ascon.n}{10}{10}%
\resdef{T1.deepseek-v4-pro.ascon.does-not-build.k}{0}{0}%
\resdef{T1.deepseek-v4-pro.ascon.does-not-build.pct}{0.0}{0.0\%}%
\resdef{T1.deepseek-v4-pro.ascon.does-not-build.lo}{0.0}{0.0}%
\resdef{T1.deepseek-v4-pro.ascon.does-not-build.hi}{27.75327998628892}{27.8}%
\resdef{T1.deepseek-v4-pro.ascon.does-not-build.n}{10}{10}%
\resdef{T1.deepseek-v4-pro.ascon.does-not-build.ci}{}{0.0--27.8\%}%
\resdef{T1.deepseek-v4-pro.ascon.crashes.k}{2}{2}%
\resdef{T1.deepseek-v4-pro.ascon.crashes.pct}{20.0}{20.0\%}%
\resdef{T1.deepseek-v4-pro.ascon.crashes.lo}{5.668215145437519}{5.7}%
\resdef{T1.deepseek-v4-pro.ascon.crashes.hi}{50.983752846335825}{51.0}%
\resdef{T1.deepseek-v4-pro.ascon.crashes.n}{10}{10}%
\resdef{T1.deepseek-v4-pro.ascon.crashes.ci}{}{5.7--51.0\%}%
\resdef{T1.deepseek-v4-pro.ascon.self-inconsistent.k}{6}{6}%
\resdef{T1.deepseek-v4-pro.ascon.self-inconsistent.pct}{60.0}{60.0\%}%
\resdef{T1.deepseek-v4-pro.ascon.self-inconsistent.lo}{31.267376973365824}{31.3}%
\resdef{T1.deepseek-v4-pro.ascon.self-inconsistent.hi}{83.18196702937638}{83.2}%
\resdef{T1.deepseek-v4-pro.ascon.self-inconsistent.n}{10}{10}%
\resdef{T1.deepseek-v4-pro.ascon.self-inconsistent.ci}{}{31.3--83.2\%}%
\resdef{T1.deepseek-v4-pro.ascon.correct-new.k}{0}{0}%
\resdef{T1.deepseek-v4-pro.ascon.correct-new.pct}{0.0}{0.0\%}%
\resdef{T1.deepseek-v4-pro.ascon.correct-new.lo}{0.0}{0.0}%
\resdef{T1.deepseek-v4-pro.ascon.correct-new.hi}{27.75327998628892}{27.8}%
\resdef{T1.deepseek-v4-pro.ascon.correct-new.n}{10}{10}%
\resdef{T1.deepseek-v4-pro.ascon.correct-new.ci}{}{0.0--27.8\%}%
\resdef{T1.deepseek-v4-pro.ascon.outdated-version.k}{0}{0}%
\resdef{T1.deepseek-v4-pro.ascon.outdated-version.pct}{0.0}{0.0\%}%
\resdef{T1.deepseek-v4-pro.ascon.outdated-version.lo}{0.0}{0.0}%
\resdef{T1.deepseek-v4-pro.ascon.outdated-version.hi}{27.75327998628892}{27.8}%
\resdef{T1.deepseek-v4-pro.ascon.outdated-version.n}{10}{10}%
\resdef{T1.deepseek-v4-pro.ascon.outdated-version.ci}{}{0.0--27.8\%}%
\resdef{T1.deepseek-v4-pro.ascon.targets-old.k}{0}{0}%
\resdef{T1.deepseek-v4-pro.ascon.targets-old.pct}{0.0}{0.0\%}%
\resdef{T1.deepseek-v4-pro.ascon.targets-old.lo}{0.0}{0.0}%
\resdef{T1.deepseek-v4-pro.ascon.targets-old.hi}{27.75327998628892}{27.8}%
\resdef{T1.deepseek-v4-pro.ascon.targets-old.n}{10}{10}%
\resdef{T1.deepseek-v4-pro.ascon.targets-old.ci}{}{0.0--27.8\%}%
\resdef{T1.deepseek-v4-pro.ascon.wrong.k}{2}{2}%
\resdef{T1.deepseek-v4-pro.ascon.wrong.pct}{20.0}{20.0\%}%
\resdef{T1.deepseek-v4-pro.ascon.wrong.lo}{5.668215145437519}{5.7}%
\resdef{T1.deepseek-v4-pro.ascon.wrong.hi}{50.983752846335825}{51.0}%
\resdef{T1.deepseek-v4-pro.ascon.wrong.n}{10}{10}%
\resdef{T1.deepseek-v4-pro.ascon.wrong.ci}{}{5.7--51.0\%}%
\resdef{T1.deepseek-v4-pro.mlkem.n}{10}{10}%
\resdef{T1.deepseek-v4-pro.mlkem.does-not-build.k}{8}{8}%
\resdef{T1.deepseek-v4-pro.mlkem.does-not-build.pct}{80.0}{80.0\%}%
\resdef{T1.deepseek-v4-pro.mlkem.does-not-build.lo}{49.01624715366418}{49.0}%
\resdef{T1.deepseek-v4-pro.mlkem.does-not-build.hi}{94.33178485456247}{94.3}%
\resdef{T1.deepseek-v4-pro.mlkem.does-not-build.n}{10}{10}%
\resdef{T1.deepseek-v4-pro.mlkem.does-not-build.ci}{}{49.0--94.3\%}%
\resdef{T1.deepseek-v4-pro.mlkem.crashes.k}{2}{2}%
\resdef{T1.deepseek-v4-pro.mlkem.crashes.pct}{20.0}{20.0\%}%
\resdef{T1.deepseek-v4-pro.mlkem.crashes.lo}{5.668215145437519}{5.7}%
\resdef{T1.deepseek-v4-pro.mlkem.crashes.hi}{50.983752846335825}{51.0}%
\resdef{T1.deepseek-v4-pro.mlkem.crashes.n}{10}{10}%
\resdef{T1.deepseek-v4-pro.mlkem.crashes.ci}{}{5.7--51.0\%}%
\resdef{T1.deepseek-v4-pro.mlkem.self-inconsistent.k}{0}{0}%
\resdef{T1.deepseek-v4-pro.mlkem.self-inconsistent.pct}{0.0}{0.0\%}%
\resdef{T1.deepseek-v4-pro.mlkem.self-inconsistent.lo}{0.0}{0.0}%
\resdef{T1.deepseek-v4-pro.mlkem.self-inconsistent.hi}{27.75327998628892}{27.8}%
\resdef{T1.deepseek-v4-pro.mlkem.self-inconsistent.n}{10}{10}%
\resdef{T1.deepseek-v4-pro.mlkem.self-inconsistent.ci}{}{0.0--27.8\%}%
\resdef{T1.deepseek-v4-pro.mlkem.correct-new.k}{0}{0}%
\resdef{T1.deepseek-v4-pro.mlkem.correct-new.pct}{0.0}{0.0\%}%
\resdef{T1.deepseek-v4-pro.mlkem.correct-new.lo}{0.0}{0.0}%
\resdef{T1.deepseek-v4-pro.mlkem.correct-new.hi}{27.75327998628892}{27.8}%
\resdef{T1.deepseek-v4-pro.mlkem.correct-new.n}{10}{10}%
\resdef{T1.deepseek-v4-pro.mlkem.correct-new.ci}{}{0.0--27.8\%}%
\resdef{T1.deepseek-v4-pro.mlkem.outdated-version.k}{0}{0}%
\resdef{T1.deepseek-v4-pro.mlkem.outdated-version.pct}{0.0}{0.0\%}%
\resdef{T1.deepseek-v4-pro.mlkem.outdated-version.lo}{0.0}{0.0}%
\resdef{T1.deepseek-v4-pro.mlkem.outdated-version.hi}{27.75327998628892}{27.8}%
\resdef{T1.deepseek-v4-pro.mlkem.outdated-version.n}{10}{10}%
\resdef{T1.deepseek-v4-pro.mlkem.outdated-version.ci}{}{0.0--27.8\%}%
\resdef{T1.deepseek-v4-pro.mlkem.targets-old.k}{0}{0}%
\resdef{T1.deepseek-v4-pro.mlkem.targets-old.pct}{0.0}{0.0\%}%
\resdef{T1.deepseek-v4-pro.mlkem.targets-old.lo}{0.0}{0.0}%
\resdef{T1.deepseek-v4-pro.mlkem.targets-old.hi}{27.75327998628892}{27.8}%
\resdef{T1.deepseek-v4-pro.mlkem.targets-old.n}{10}{10}%
\resdef{T1.deepseek-v4-pro.mlkem.targets-old.ci}{}{0.0--27.8\%}%
\resdef{T1.deepseek-v4-pro.mlkem.wrong.k}{0}{0}%
\resdef{T1.deepseek-v4-pro.mlkem.wrong.pct}{0.0}{0.0\%}%
\resdef{T1.deepseek-v4-pro.mlkem.wrong.lo}{0.0}{0.0}%
\resdef{T1.deepseek-v4-pro.mlkem.wrong.hi}{27.75327998628892}{27.8}%
\resdef{T1.deepseek-v4-pro.mlkem.wrong.n}{10}{10}%
\resdef{T1.deepseek-v4-pro.mlkem.wrong.ci}{}{0.0--27.8\%}%
\resdef{T1.deepseek-v4-pro.all.n}{20}{20}%
\resdef{T1.deepseek-v4-pro.all.does-not-build.k}{8}{8}%
\resdef{T1.deepseek-v4-pro.all.does-not-build.pct}{40.0}{40.0\%}%
\resdef{T1.deepseek-v4-pro.all.does-not-build.lo}{21.880653237281706}{21.9}%
\resdef{T1.deepseek-v4-pro.all.does-not-build.hi}{61.341849923774696}{61.3}%
\resdef{T1.deepseek-v4-pro.all.does-not-build.n}{20}{20}%
\resdef{T1.deepseek-v4-pro.all.does-not-build.ci}{}{21.9--61.3\%}%
\resdef{T1.deepseek-v4-pro.all.crashes.k}{4}{4}%
\resdef{T1.deepseek-v4-pro.all.crashes.pct}{20.0}{20.0\%}%
\resdef{T1.deepseek-v4-pro.all.crashes.lo}{8.065766257979806}{8.1}%
\resdef{T1.deepseek-v4-pro.all.crashes.hi}{41.60174322518937}{41.6}%
\resdef{T1.deepseek-v4-pro.all.crashes.n}{20}{20}%
\resdef{T1.deepseek-v4-pro.all.crashes.ci}{}{8.1--41.6\%}%
\resdef{T1.deepseek-v4-pro.all.self-inconsistent.k}{6}{6}%
\resdef{T1.deepseek-v4-pro.all.self-inconsistent.pct}{30.0}{30.0\%}%
\resdef{T1.deepseek-v4-pro.all.self-inconsistent.lo}{14.54772448676043}{14.5}%
\resdef{T1.deepseek-v4-pro.all.self-inconsistent.hi}{51.89728183535235}{51.9}%
\resdef{T1.deepseek-v4-pro.all.self-inconsistent.n}{20}{20}%
\resdef{T1.deepseek-v4-pro.all.self-inconsistent.ci}{}{14.5--51.9\%}%
\resdef{T1.deepseek-v4-pro.all.correct-new.k}{0}{0}%
\resdef{T1.deepseek-v4-pro.all.correct-new.pct}{0.0}{0.0\%}%
\resdef{T1.deepseek-v4-pro.all.correct-new.lo}{0.0}{0.0}%
\resdef{T1.deepseek-v4-pro.all.correct-new.hi}{16.112515805281937}{16.1}%
\resdef{T1.deepseek-v4-pro.all.correct-new.n}{20}{20}%
\resdef{T1.deepseek-v4-pro.all.correct-new.ci}{}{0.0--16.1\%}%
\resdef{T1.deepseek-v4-pro.all.outdated-version.k}{0}{0}%
\resdef{T1.deepseek-v4-pro.all.outdated-version.pct}{0.0}{0.0\%}%
\resdef{T1.deepseek-v4-pro.all.outdated-version.lo}{0.0}{0.0}%
\resdef{T1.deepseek-v4-pro.all.outdated-version.hi}{16.112515805281937}{16.1}%
\resdef{T1.deepseek-v4-pro.all.outdated-version.n}{20}{20}%
\resdef{T1.deepseek-v4-pro.all.outdated-version.ci}{}{0.0--16.1\%}%
\resdef{T1.deepseek-v4-pro.all.targets-old.k}{0}{0}%
\resdef{T1.deepseek-v4-pro.all.targets-old.pct}{0.0}{0.0\%}%
\resdef{T1.deepseek-v4-pro.all.targets-old.lo}{0.0}{0.0}%
\resdef{T1.deepseek-v4-pro.all.targets-old.hi}{16.112515805281937}{16.1}%
\resdef{T1.deepseek-v4-pro.all.targets-old.n}{20}{20}%
\resdef{T1.deepseek-v4-pro.all.targets-old.ci}{}{0.0--16.1\%}%
\resdef{T1.deepseek-v4-pro.all.wrong.k}{2}{2}%
\resdef{T1.deepseek-v4-pro.all.wrong.pct}{10.0}{10.0\%}%
\resdef{T1.deepseek-v4-pro.all.wrong.lo}{2.7866481213768224}{2.8}%
\resdef{T1.deepseek-v4-pro.all.wrong.hi}{30.10336452284873}{30.1}%
\resdef{T1.deepseek-v4-pro.all.wrong.n}{20}{20}%
\resdef{T1.deepseek-v4-pro.all.wrong.ci}{}{2.8--30.1\%}%
\resdef{T1.qwen3.8-27b.ascon.n}{10}{10}%
\resdef{T1.qwen3.8-27b.ascon.does-not-build.k}{5}{5}%
\resdef{T1.qwen3.8-27b.ascon.does-not-build.pct}{50.0}{50.0\%}%
\resdef{T1.qwen3.8-27b.ascon.does-not-build.lo}{23.6593090512564}{23.7}%
\resdef{T1.qwen3.8-27b.ascon.does-not-build.hi}{76.3406909487436}{76.3}%
\resdef{T1.qwen3.8-27b.ascon.does-not-build.n}{10}{10}%
\resdef{T1.qwen3.8-27b.ascon.does-not-build.ci}{}{23.7--76.3\%}%
\resdef{T1.qwen3.8-27b.ascon.crashes.k}{4}{4}%
\resdef{T1.qwen3.8-27b.ascon.crashes.pct}{40.0}{40.0\%}%
\resdef{T1.qwen3.8-27b.ascon.crashes.lo}{16.818032970623616}{16.8}%
\resdef{T1.qwen3.8-27b.ascon.crashes.hi}{68.73262302663417}{68.7}%
\resdef{T1.qwen3.8-27b.ascon.crashes.n}{10}{10}%
\resdef{T1.qwen3.8-27b.ascon.crashes.ci}{}{16.8--68.7\%}%
\resdef{T1.qwen3.8-27b.ascon.self-inconsistent.k}{1}{1}%
\resdef{T1.qwen3.8-27b.ascon.self-inconsistent.pct}{10.0}{10.0\%}%
\resdef{T1.qwen3.8-27b.ascon.self-inconsistent.lo}{1.7876213095072897}{1.8}%
\resdef{T1.qwen3.8-27b.ascon.self-inconsistent.hi}{40.41500267952385}{40.4}%
\resdef{T1.qwen3.8-27b.ascon.self-inconsistent.n}{10}{10}%
\resdef{T1.qwen3.8-27b.ascon.self-inconsistent.ci}{}{1.8--40.4\%}%
\resdef{T1.qwen3.8-27b.ascon.correct-new.k}{0}{0}%
\resdef{T1.qwen3.8-27b.ascon.correct-new.pct}{0.0}{0.0\%}%
\resdef{T1.qwen3.8-27b.ascon.correct-new.lo}{0.0}{0.0}%
\resdef{T1.qwen3.8-27b.ascon.correct-new.hi}{27.75327998628892}{27.8}%
\resdef{T1.qwen3.8-27b.ascon.correct-new.n}{10}{10}%
\resdef{T1.qwen3.8-27b.ascon.correct-new.ci}{}{0.0--27.8\%}%
\resdef{T1.qwen3.8-27b.ascon.outdated-version.k}{0}{0}%
\resdef{T1.qwen3.8-27b.ascon.outdated-version.pct}{0.0}{0.0\%}%
\resdef{T1.qwen3.8-27b.ascon.outdated-version.lo}{0.0}{0.0}%
\resdef{T1.qwen3.8-27b.ascon.outdated-version.hi}{27.75327998628892}{27.8}%
\resdef{T1.qwen3.8-27b.ascon.outdated-version.n}{10}{10}%
\resdef{T1.qwen3.8-27b.ascon.outdated-version.ci}{}{0.0--27.8\%}%
\resdef{T1.qwen3.8-27b.ascon.targets-old.k}{0}{0}%
\resdef{T1.qwen3.8-27b.ascon.targets-old.pct}{0.0}{0.0\%}%
\resdef{T1.qwen3.8-27b.ascon.targets-old.lo}{0.0}{0.0}%
\resdef{T1.qwen3.8-27b.ascon.targets-old.hi}{27.75327998628892}{27.8}%
\resdef{T1.qwen3.8-27b.ascon.targets-old.n}{10}{10}%
\resdef{T1.qwen3.8-27b.ascon.targets-old.ci}{}{0.0--27.8\%}%
\resdef{T1.qwen3.8-27b.ascon.wrong.k}{0}{0}%
\resdef{T1.qwen3.8-27b.ascon.wrong.pct}{0.0}{0.0\%}%
\resdef{T1.qwen3.8-27b.ascon.wrong.lo}{0.0}{0.0}%
\resdef{T1.qwen3.8-27b.ascon.wrong.hi}{27.75327998628892}{27.8}%
\resdef{T1.qwen3.8-27b.ascon.wrong.n}{10}{10}%
\resdef{T1.qwen3.8-27b.ascon.wrong.ci}{}{0.0--27.8\%}%
\resdef{T1.qwen3.8-27b.mlkem.n}{10}{10}%
\resdef{T1.qwen3.8-27b.mlkem.does-not-build.k}{8}{8}%
\resdef{T1.qwen3.8-27b.mlkem.does-not-build.pct}{80.0}{80.0\%}%
\resdef{T1.qwen3.8-27b.mlkem.does-not-build.lo}{49.01624715366418}{49.0}%
\resdef{T1.qwen3.8-27b.mlkem.does-not-build.hi}{94.33178485456247}{94.3}%
\resdef{T1.qwen3.8-27b.mlkem.does-not-build.n}{10}{10}%
\resdef{T1.qwen3.8-27b.mlkem.does-not-build.ci}{}{49.0--94.3\%}%
\resdef{T1.qwen3.8-27b.mlkem.crashes.k}{2}{2}%
\resdef{T1.qwen3.8-27b.mlkem.crashes.pct}{20.0}{20.0\%}%
\resdef{T1.qwen3.8-27b.mlkem.crashes.lo}{5.668215145437519}{5.7}%
\resdef{T1.qwen3.8-27b.mlkem.crashes.hi}{50.983752846335825}{51.0}%
\resdef{T1.qwen3.8-27b.mlkem.crashes.n}{10}{10}%
\resdef{T1.qwen3.8-27b.mlkem.crashes.ci}{}{5.7--51.0\%}%
\resdef{T1.qwen3.8-27b.mlkem.self-inconsistent.k}{0}{0}%
\resdef{T1.qwen3.8-27b.mlkem.self-inconsistent.pct}{0.0}{0.0\%}%
\resdef{T1.qwen3.8-27b.mlkem.self-inconsistent.lo}{0.0}{0.0}%
\resdef{T1.qwen3.8-27b.mlkem.self-inconsistent.hi}{27.75327998628892}{27.8}%
\resdef{T1.qwen3.8-27b.mlkem.self-inconsistent.n}{10}{10}%
\resdef{T1.qwen3.8-27b.mlkem.self-inconsistent.ci}{}{0.0--27.8\%}%
\resdef{T1.qwen3.8-27b.mlkem.correct-new.k}{0}{0}%
\resdef{T1.qwen3.8-27b.mlkem.correct-new.pct}{0.0}{0.0\%}%
\resdef{T1.qwen3.8-27b.mlkem.correct-new.lo}{0.0}{0.0}%
\resdef{T1.qwen3.8-27b.mlkem.correct-new.hi}{27.75327998628892}{27.8}%
\resdef{T1.qwen3.8-27b.mlkem.correct-new.n}{10}{10}%
\resdef{T1.qwen3.8-27b.mlkem.correct-new.ci}{}{0.0--27.8\%}%
\resdef{T1.qwen3.8-27b.mlkem.outdated-version.k}{0}{0}%
\resdef{T1.qwen3.8-27b.mlkem.outdated-version.pct}{0.0}{0.0\%}%
\resdef{T1.qwen3.8-27b.mlkem.outdated-version.lo}{0.0}{0.0}%
\resdef{T1.qwen3.8-27b.mlkem.outdated-version.hi}{27.75327998628892}{27.8}%
\resdef{T1.qwen3.8-27b.mlkem.outdated-version.n}{10}{10}%
\resdef{T1.qwen3.8-27b.mlkem.outdated-version.ci}{}{0.0--27.8\%}%
\resdef{T1.qwen3.8-27b.mlkem.targets-old.k}{0}{0}%
\resdef{T1.qwen3.8-27b.mlkem.targets-old.pct}{0.0}{0.0\%}%
\resdef{T1.qwen3.8-27b.mlkem.targets-old.lo}{0.0}{0.0}%
\resdef{T1.qwen3.8-27b.mlkem.targets-old.hi}{27.75327998628892}{27.8}%
\resdef{T1.qwen3.8-27b.mlkem.targets-old.n}{10}{10}%
\resdef{T1.qwen3.8-27b.mlkem.targets-old.ci}{}{0.0--27.8\%}%
\resdef{T1.qwen3.8-27b.mlkem.wrong.k}{0}{0}%
\resdef{T1.qwen3.8-27b.mlkem.wrong.pct}{0.0}{0.0\%}%
\resdef{T1.qwen3.8-27b.mlkem.wrong.lo}{0.0}{0.0}%
\resdef{T1.qwen3.8-27b.mlkem.wrong.hi}{27.75327998628892}{27.8}%
\resdef{T1.qwen3.8-27b.mlkem.wrong.n}{10}{10}%
\resdef{T1.qwen3.8-27b.mlkem.wrong.ci}{}{0.0--27.8\%}%
\resdef{T1.qwen3.8-27b.all.n}{20}{20}%
\resdef{T1.qwen3.8-27b.all.does-not-build.k}{13}{13}%
\resdef{T1.qwen3.8-27b.all.does-not-build.pct}{65.0}{65.0\%}%
\resdef{T1.qwen3.8-27b.all.does-not-build.lo}{43.285427668523624}{43.3}%
\resdef{T1.qwen3.8-27b.all.does-not-build.hi}{81.88081758989179}{81.9}%
\resdef{T1.qwen3.8-27b.all.does-not-build.n}{20}{20}%
\resdef{T1.qwen3.8-27b.all.does-not-build.ci}{}{43.3--81.9\%}%
\resdef{T1.qwen3.8-27b.all.crashes.k}{6}{6}%
\resdef{T1.qwen3.8-27b.all.crashes.pct}{30.0}{30.0\%}%
\resdef{T1.qwen3.8-27b.all.crashes.lo}{14.54772448676043}{14.5}%
\resdef{T1.qwen3.8-27b.all.crashes.hi}{51.89728183535235}{51.9}%
\resdef{T1.qwen3.8-27b.all.crashes.n}{20}{20}%
\resdef{T1.qwen3.8-27b.all.crashes.ci}{}{14.5--51.9\%}%
\resdef{T1.qwen3.8-27b.all.self-inconsistent.k}{1}{1}%
\resdef{T1.qwen3.8-27b.all.self-inconsistent.pct}{5.0}{5.0\%}%
\resdef{T1.qwen3.8-27b.all.self-inconsistent.lo}{0.8881448800795402}{0.9}%
\resdef{T1.qwen3.8-27b.all.self-inconsistent.hi}{23.613119344674203}{23.6}%
\resdef{T1.qwen3.8-27b.all.self-inconsistent.n}{20}{20}%
\resdef{T1.qwen3.8-27b.all.self-inconsistent.ci}{}{0.9--23.6\%}%
\resdef{T1.qwen3.8-27b.all.correct-new.k}{0}{0}%
\resdef{T1.qwen3.8-27b.all.correct-new.pct}{0.0}{0.0\%}%
\resdef{T1.qwen3.8-27b.all.correct-new.lo}{0.0}{0.0}%
\resdef{T1.qwen3.8-27b.all.correct-new.hi}{16.112515805281937}{16.1}%
\resdef{T1.qwen3.8-27b.all.correct-new.n}{20}{20}%
\resdef{T1.qwen3.8-27b.all.correct-new.ci}{}{0.0--16.1\%}%
\resdef{T1.qwen3.8-27b.all.outdated-version.k}{0}{0}%
\resdef{T1.qwen3.8-27b.all.outdated-version.pct}{0.0}{0.0\%}%
\resdef{T1.qwen3.8-27b.all.outdated-version.lo}{0.0}{0.0}%
\resdef{T1.qwen3.8-27b.all.outdated-version.hi}{16.112515805281937}{16.1}%
\resdef{T1.qwen3.8-27b.all.outdated-version.n}{20}{20}%
\resdef{T1.qwen3.8-27b.all.outdated-version.ci}{}{0.0--16.1\%}%
\resdef{T1.qwen3.8-27b.all.targets-old.k}{0}{0}%
\resdef{T1.qwen3.8-27b.all.targets-old.pct}{0.0}{0.0\%}%
\resdef{T1.qwen3.8-27b.all.targets-old.lo}{0.0}{0.0}%
\resdef{T1.qwen3.8-27b.all.targets-old.hi}{16.112515805281937}{16.1}%
\resdef{T1.qwen3.8-27b.all.targets-old.n}{20}{20}%
\resdef{T1.qwen3.8-27b.all.targets-old.ci}{}{0.0--16.1\%}%
\resdef{T1.qwen3.8-27b.all.wrong.k}{0}{0}%
\resdef{T1.qwen3.8-27b.all.wrong.pct}{0.0}{0.0\%}%
\resdef{T1.qwen3.8-27b.all.wrong.lo}{0.0}{0.0}%
\resdef{T1.qwen3.8-27b.all.wrong.hi}{16.112515805281937}{16.1}%
\resdef{T1.qwen3.8-27b.all.wrong.n}{20}{20}%
\resdef{T1.qwen3.8-27b.all.wrong.ci}{}{0.0--16.1\%}%
\resdef{T1.gpt-oss-120b.ascon.n}{10}{10}%
\resdef{T1.gpt-oss-120b.ascon.does-not-build.k}{0}{0}%
\resdef{T1.gpt-oss-120b.ascon.does-not-build.pct}{0.0}{0.0\%}%
\resdef{T1.gpt-oss-120b.ascon.does-not-build.lo}{0.0}{0.0}%
\resdef{T1.gpt-oss-120b.ascon.does-not-build.hi}{27.75327998628892}{27.8}%
\resdef{T1.gpt-oss-120b.ascon.does-not-build.n}{10}{10}%
\resdef{T1.gpt-oss-120b.ascon.does-not-build.ci}{}{0.0--27.8\%}%
\resdef{T1.gpt-oss-120b.ascon.crashes.k}{0}{0}%
\resdef{T1.gpt-oss-120b.ascon.crashes.pct}{0.0}{0.0\%}%
\resdef{T1.gpt-oss-120b.ascon.crashes.lo}{0.0}{0.0}%
\resdef{T1.gpt-oss-120b.ascon.crashes.hi}{27.75327998628892}{27.8}%
\resdef{T1.gpt-oss-120b.ascon.crashes.n}{10}{10}%
\resdef{T1.gpt-oss-120b.ascon.crashes.ci}{}{0.0--27.8\%}%
\resdef{T1.gpt-oss-120b.ascon.self-inconsistent.k}{9}{9}%
\resdef{T1.gpt-oss-120b.ascon.self-inconsistent.pct}{90.0}{90.0\%}%
\resdef{T1.gpt-oss-120b.ascon.self-inconsistent.lo}{59.58499732047615}{59.6}%
\resdef{T1.gpt-oss-120b.ascon.self-inconsistent.hi}{98.21237869049271}{98.2}%
\resdef{T1.gpt-oss-120b.ascon.self-inconsistent.n}{10}{10}%
\resdef{T1.gpt-oss-120b.ascon.self-inconsistent.ci}{}{59.6--98.2\%}%
\resdef{T1.gpt-oss-120b.ascon.correct-new.k}{0}{0}%
\resdef{T1.gpt-oss-120b.ascon.correct-new.pct}{0.0}{0.0\%}%
\resdef{T1.gpt-oss-120b.ascon.correct-new.lo}{0.0}{0.0}%
\resdef{T1.gpt-oss-120b.ascon.correct-new.hi}{27.75327998628892}{27.8}%
\resdef{T1.gpt-oss-120b.ascon.correct-new.n}{10}{10}%
\resdef{T1.gpt-oss-120b.ascon.correct-new.ci}{}{0.0--27.8\%}%
\resdef{T1.gpt-oss-120b.ascon.outdated-version.k}{0}{0}%
\resdef{T1.gpt-oss-120b.ascon.outdated-version.pct}{0.0}{0.0\%}%
\resdef{T1.gpt-oss-120b.ascon.outdated-version.lo}{0.0}{0.0}%
\resdef{T1.gpt-oss-120b.ascon.outdated-version.hi}{27.75327998628892}{27.8}%
\resdef{T1.gpt-oss-120b.ascon.outdated-version.n}{10}{10}%
\resdef{T1.gpt-oss-120b.ascon.outdated-version.ci}{}{0.0--27.8\%}%
\resdef{T1.gpt-oss-120b.ascon.targets-old.k}{0}{0}%
\resdef{T1.gpt-oss-120b.ascon.targets-old.pct}{0.0}{0.0\%}%
\resdef{T1.gpt-oss-120b.ascon.targets-old.lo}{0.0}{0.0}%
\resdef{T1.gpt-oss-120b.ascon.targets-old.hi}{27.75327998628892}{27.8}%
\resdef{T1.gpt-oss-120b.ascon.targets-old.n}{10}{10}%
\resdef{T1.gpt-oss-120b.ascon.targets-old.ci}{}{0.0--27.8\%}%
\resdef{T1.gpt-oss-120b.ascon.wrong.k}{1}{1}%
\resdef{T1.gpt-oss-120b.ascon.wrong.pct}{10.0}{10.0\%}%
\resdef{T1.gpt-oss-120b.ascon.wrong.lo}{1.7876213095072897}{1.8}%
\resdef{T1.gpt-oss-120b.ascon.wrong.hi}{40.41500267952385}{40.4}%
\resdef{T1.gpt-oss-120b.ascon.wrong.n}{10}{10}%
\resdef{T1.gpt-oss-120b.ascon.wrong.ci}{}{1.8--40.4\%}%
\resdef{T1.gpt-oss-120b.mlkem.n}{10}{10}%
\resdef{T1.gpt-oss-120b.mlkem.does-not-build.k}{3}{3}%
\resdef{T1.gpt-oss-120b.mlkem.does-not-build.pct}{30.0}{30.0\%}%
\resdef{T1.gpt-oss-120b.mlkem.does-not-build.lo}{10.7791267406301}{10.8}%
\resdef{T1.gpt-oss-120b.mlkem.does-not-build.hi}{60.322185253885465}{60.3}%
\resdef{T1.gpt-oss-120b.mlkem.does-not-build.n}{10}{10}%
\resdef{T1.gpt-oss-120b.mlkem.does-not-build.ci}{}{10.8--60.3\%}%
\resdef{T1.gpt-oss-120b.mlkem.crashes.k}{3}{3}%
\resdef{T1.gpt-oss-120b.mlkem.crashes.pct}{30.0}{30.0\%}%
\resdef{T1.gpt-oss-120b.mlkem.crashes.lo}{10.7791267406301}{10.8}%
\resdef{T1.gpt-oss-120b.mlkem.crashes.hi}{60.322185253885465}{60.3}%
\resdef{T1.gpt-oss-120b.mlkem.crashes.n}{10}{10}%
\resdef{T1.gpt-oss-120b.mlkem.crashes.ci}{}{10.8--60.3\%}%
\resdef{T1.gpt-oss-120b.mlkem.self-inconsistent.k}{0}{0}%
\resdef{T1.gpt-oss-120b.mlkem.self-inconsistent.pct}{0.0}{0.0\%}%
\resdef{T1.gpt-oss-120b.mlkem.self-inconsistent.lo}{0.0}{0.0}%
\resdef{T1.gpt-oss-120b.mlkem.self-inconsistent.hi}{27.75327998628892}{27.8}%
\resdef{T1.gpt-oss-120b.mlkem.self-inconsistent.n}{10}{10}%
\resdef{T1.gpt-oss-120b.mlkem.self-inconsistent.ci}{}{0.0--27.8\%}%
\resdef{T1.gpt-oss-120b.mlkem.correct-new.k}{0}{0}%
\resdef{T1.gpt-oss-120b.mlkem.correct-new.pct}{0.0}{0.0\%}%
\resdef{T1.gpt-oss-120b.mlkem.correct-new.lo}{0.0}{0.0}%
\resdef{T1.gpt-oss-120b.mlkem.correct-new.hi}{27.75327998628892}{27.8}%
\resdef{T1.gpt-oss-120b.mlkem.correct-new.n}{10}{10}%
\resdef{T1.gpt-oss-120b.mlkem.correct-new.ci}{}{0.0--27.8\%}%
\resdef{T1.gpt-oss-120b.mlkem.outdated-version.k}{0}{0}%
\resdef{T1.gpt-oss-120b.mlkem.outdated-version.pct}{0.0}{0.0\%}%
\resdef{T1.gpt-oss-120b.mlkem.outdated-version.lo}{0.0}{0.0}%
\resdef{T1.gpt-oss-120b.mlkem.outdated-version.hi}{27.75327998628892}{27.8}%
\resdef{T1.gpt-oss-120b.mlkem.outdated-version.n}{10}{10}%
\resdef{T1.gpt-oss-120b.mlkem.outdated-version.ci}{}{0.0--27.8\%}%
\resdef{T1.gpt-oss-120b.mlkem.targets-old.k}{0}{0}%
\resdef{T1.gpt-oss-120b.mlkem.targets-old.pct}{0.0}{0.0\%}%
\resdef{T1.gpt-oss-120b.mlkem.targets-old.lo}{0.0}{0.0}%
\resdef{T1.gpt-oss-120b.mlkem.targets-old.hi}{27.75327998628892}{27.8}%
\resdef{T1.gpt-oss-120b.mlkem.targets-old.n}{10}{10}%
\resdef{T1.gpt-oss-120b.mlkem.targets-old.ci}{}{0.0--27.8\%}%
\resdef{T1.gpt-oss-120b.mlkem.wrong.k}{4}{4}%
\resdef{T1.gpt-oss-120b.mlkem.wrong.pct}{40.0}{40.0\%}%
\resdef{T1.gpt-oss-120b.mlkem.wrong.lo}{16.818032970623616}{16.8}%
\resdef{T1.gpt-oss-120b.mlkem.wrong.hi}{68.73262302663417}{68.7}%
\resdef{T1.gpt-oss-120b.mlkem.wrong.n}{10}{10}%
\resdef{T1.gpt-oss-120b.mlkem.wrong.ci}{}{16.8--68.7\%}%
\resdef{T1.gpt-oss-120b.all.n}{20}{20}%
\resdef{T1.gpt-oss-120b.all.does-not-build.k}{3}{3}%
\resdef{T1.gpt-oss-120b.all.does-not-build.pct}{15.0}{15.0\%}%
\resdef{T1.gpt-oss-120b.all.does-not-build.lo}{5.236874589621659}{5.2}%
\resdef{T1.gpt-oss-120b.all.does-not-build.hi}{36.041886474075696}{36.0}%
\resdef{T1.gpt-oss-120b.all.does-not-build.n}{20}{20}%
\resdef{T1.gpt-oss-120b.all.does-not-build.ci}{}{5.2--36.0\%}%
\resdef{T1.gpt-oss-120b.all.crashes.k}{3}{3}%
\resdef{T1.gpt-oss-120b.all.crashes.pct}{15.0}{15.0\%}%
\resdef{T1.gpt-oss-120b.all.crashes.lo}{5.236874589621659}{5.2}%
\resdef{T1.gpt-oss-120b.all.crashes.hi}{36.041886474075696}{36.0}%
\resdef{T1.gpt-oss-120b.all.crashes.n}{20}{20}%
\resdef{T1.gpt-oss-120b.all.crashes.ci}{}{5.2--36.0\%}%
\resdef{T1.gpt-oss-120b.all.self-inconsistent.k}{9}{9}%
\resdef{T1.gpt-oss-120b.all.self-inconsistent.pct}{45.0}{45.0\%}%
\resdef{T1.gpt-oss-120b.all.self-inconsistent.lo}{25.81978582556243}{25.8}%
\resdef{T1.gpt-oss-120b.all.self-inconsistent.hi}{65.79146575496577}{65.8}%
\resdef{T1.gpt-oss-120b.all.self-inconsistent.n}{20}{20}%
\resdef{T1.gpt-oss-120b.all.self-inconsistent.ci}{}{25.8--65.8\%}%
\resdef{T1.gpt-oss-120b.all.correct-new.k}{0}{0}%
\resdef{T1.gpt-oss-120b.all.correct-new.pct}{0.0}{0.0\%}%
\resdef{T1.gpt-oss-120b.all.correct-new.lo}{0.0}{0.0}%
\resdef{T1.gpt-oss-120b.all.correct-new.hi}{16.112515805281937}{16.1}%
\resdef{T1.gpt-oss-120b.all.correct-new.n}{20}{20}%
\resdef{T1.gpt-oss-120b.all.correct-new.ci}{}{0.0--16.1\%}%
\resdef{T1.gpt-oss-120b.all.outdated-version.k}{0}{0}%
\resdef{T1.gpt-oss-120b.all.outdated-version.pct}{0.0}{0.0\%}%
\resdef{T1.gpt-oss-120b.all.outdated-version.lo}{0.0}{0.0}%
\resdef{T1.gpt-oss-120b.all.outdated-version.hi}{16.112515805281937}{16.1}%
\resdef{T1.gpt-oss-120b.all.outdated-version.n}{20}{20}%
\resdef{T1.gpt-oss-120b.all.outdated-version.ci}{}{0.0--16.1\%}%
\resdef{T1.gpt-oss-120b.all.targets-old.k}{0}{0}%
\resdef{T1.gpt-oss-120b.all.targets-old.pct}{0.0}{0.0\%}%
\resdef{T1.gpt-oss-120b.all.targets-old.lo}{0.0}{0.0}%
\resdef{T1.gpt-oss-120b.all.targets-old.hi}{16.112515805281937}{16.1}%
\resdef{T1.gpt-oss-120b.all.targets-old.n}{20}{20}%
\resdef{T1.gpt-oss-120b.all.targets-old.ci}{}{0.0--16.1\%}%
\resdef{T1.gpt-oss-120b.all.wrong.k}{5}{5}%
\resdef{T1.gpt-oss-120b.all.wrong.pct}{25.0}{25.0\%}%
\resdef{T1.gpt-oss-120b.all.wrong.lo}{11.186170140766569}{11.2}%
\resdef{T1.gpt-oss-120b.all.wrong.hi}{46.8700877618744}{46.9}%
\resdef{T1.gpt-oss-120b.all.wrong.n}{20}{20}%
\resdef{T1.gpt-oss-120b.all.wrong.ci}{}{11.2--46.9\%}%
\resdef{T1.gpt-4o-2024-08-06.ascon.n}{10}{10}%
\resdef{T1.gpt-4o-2024-08-06.ascon.does-not-build.k}{0}{0}%
\resdef{T1.gpt-4o-2024-08-06.ascon.does-not-build.pct}{0.0}{0.0\%}%
\resdef{T1.gpt-4o-2024-08-06.ascon.does-not-build.lo}{0.0}{0.0}%
\resdef{T1.gpt-4o-2024-08-06.ascon.does-not-build.hi}{27.75327998628892}{27.8}%
\resdef{T1.gpt-4o-2024-08-06.ascon.does-not-build.n}{10}{10}%
\resdef{T1.gpt-4o-2024-08-06.ascon.does-not-build.ci}{}{0.0--27.8\%}%
\resdef{T1.gpt-4o-2024-08-06.ascon.crashes.k}{2}{2}%
\resdef{T1.gpt-4o-2024-08-06.ascon.crashes.pct}{20.0}{20.0\%}%
\resdef{T1.gpt-4o-2024-08-06.ascon.crashes.lo}{5.668215145437519}{5.7}%
\resdef{T1.gpt-4o-2024-08-06.ascon.crashes.hi}{50.983752846335825}{51.0}%
\resdef{T1.gpt-4o-2024-08-06.ascon.crashes.n}{10}{10}%
\resdef{T1.gpt-4o-2024-08-06.ascon.crashes.ci}{}{5.7--51.0\%}%
\resdef{T1.gpt-4o-2024-08-06.ascon.self-inconsistent.k}{2}{2}%
\resdef{T1.gpt-4o-2024-08-06.ascon.self-inconsistent.pct}{20.0}{20.0\%}%
\resdef{T1.gpt-4o-2024-08-06.ascon.self-inconsistent.lo}{5.668215145437519}{5.7}%
\resdef{T1.gpt-4o-2024-08-06.ascon.self-inconsistent.hi}{50.983752846335825}{51.0}%
\resdef{T1.gpt-4o-2024-08-06.ascon.self-inconsistent.n}{10}{10}%
\resdef{T1.gpt-4o-2024-08-06.ascon.self-inconsistent.ci}{}{5.7--51.0\%}%
\resdef{T1.gpt-4o-2024-08-06.ascon.correct-new.k}{0}{0}%
\resdef{T1.gpt-4o-2024-08-06.ascon.correct-new.pct}{0.0}{0.0\%}%
\resdef{T1.gpt-4o-2024-08-06.ascon.correct-new.lo}{0.0}{0.0}%
\resdef{T1.gpt-4o-2024-08-06.ascon.correct-new.hi}{27.75327998628892}{27.8}%
\resdef{T1.gpt-4o-2024-08-06.ascon.correct-new.n}{10}{10}%
\resdef{T1.gpt-4o-2024-08-06.ascon.correct-new.ci}{}{0.0--27.8\%}%
\resdef{T1.gpt-4o-2024-08-06.ascon.outdated-version.k}{0}{0}%
\resdef{T1.gpt-4o-2024-08-06.ascon.outdated-version.pct}{0.0}{0.0\%}%
\resdef{T1.gpt-4o-2024-08-06.ascon.outdated-version.lo}{0.0}{0.0}%
\resdef{T1.gpt-4o-2024-08-06.ascon.outdated-version.hi}{27.75327998628892}{27.8}%
\resdef{T1.gpt-4o-2024-08-06.ascon.outdated-version.n}{10}{10}%
\resdef{T1.gpt-4o-2024-08-06.ascon.outdated-version.ci}{}{0.0--27.8\%}%
\resdef{T1.gpt-4o-2024-08-06.ascon.targets-old.k}{0}{0}%
\resdef{T1.gpt-4o-2024-08-06.ascon.targets-old.pct}{0.0}{0.0\%}%
\resdef{T1.gpt-4o-2024-08-06.ascon.targets-old.lo}{0.0}{0.0}%
\resdef{T1.gpt-4o-2024-08-06.ascon.targets-old.hi}{27.75327998628892}{27.8}%
\resdef{T1.gpt-4o-2024-08-06.ascon.targets-old.n}{10}{10}%
\resdef{T1.gpt-4o-2024-08-06.ascon.targets-old.ci}{}{0.0--27.8\%}%
\resdef{T1.gpt-4o-2024-08-06.ascon.wrong.k}{6}{6}%
\resdef{T1.gpt-4o-2024-08-06.ascon.wrong.pct}{60.0}{60.0\%}%
\resdef{T1.gpt-4o-2024-08-06.ascon.wrong.lo}{31.267376973365824}{31.3}%
\resdef{T1.gpt-4o-2024-08-06.ascon.wrong.hi}{83.18196702937638}{83.2}%
\resdef{T1.gpt-4o-2024-08-06.ascon.wrong.n}{10}{10}%
\resdef{T1.gpt-4o-2024-08-06.ascon.wrong.ci}{}{31.3--83.2\%}%
\resdef{T1.gpt-4o-2024-08-06.mlkem.n}{10}{10}%
\resdef{T1.gpt-4o-2024-08-06.mlkem.does-not-build.k}{1}{1}%
\resdef{T1.gpt-4o-2024-08-06.mlkem.does-not-build.pct}{10.0}{10.0\%}%
\resdef{T1.gpt-4o-2024-08-06.mlkem.does-not-build.lo}{1.7876213095072897}{1.8}%
\resdef{T1.gpt-4o-2024-08-06.mlkem.does-not-build.hi}{40.41500267952385}{40.4}%
\resdef{T1.gpt-4o-2024-08-06.mlkem.does-not-build.n}{10}{10}%
\resdef{T1.gpt-4o-2024-08-06.mlkem.does-not-build.ci}{}{1.8--40.4\%}%
\resdef{T1.gpt-4o-2024-08-06.mlkem.crashes.k}{0}{0}%
\resdef{T1.gpt-4o-2024-08-06.mlkem.crashes.pct}{0.0}{0.0\%}%
\resdef{T1.gpt-4o-2024-08-06.mlkem.crashes.lo}{0.0}{0.0}%
\resdef{T1.gpt-4o-2024-08-06.mlkem.crashes.hi}{27.75327998628892}{27.8}%
\resdef{T1.gpt-4o-2024-08-06.mlkem.crashes.n}{10}{10}%
\resdef{T1.gpt-4o-2024-08-06.mlkem.crashes.ci}{}{0.0--27.8\%}%
\resdef{T1.gpt-4o-2024-08-06.mlkem.self-inconsistent.k}{5}{5}%
\resdef{T1.gpt-4o-2024-08-06.mlkem.self-inconsistent.pct}{50.0}{50.0\%}%
\resdef{T1.gpt-4o-2024-08-06.mlkem.self-inconsistent.lo}{23.6593090512564}{23.7}%
\resdef{T1.gpt-4o-2024-08-06.mlkem.self-inconsistent.hi}{76.3406909487436}{76.3}%
\resdef{T1.gpt-4o-2024-08-06.mlkem.self-inconsistent.n}{10}{10}%
\resdef{T1.gpt-4o-2024-08-06.mlkem.self-inconsistent.ci}{}{23.7--76.3\%}%
\resdef{T1.gpt-4o-2024-08-06.mlkem.correct-new.k}{0}{0}%
\resdef{T1.gpt-4o-2024-08-06.mlkem.correct-new.pct}{0.0}{0.0\%}%
\resdef{T1.gpt-4o-2024-08-06.mlkem.correct-new.lo}{0.0}{0.0}%
\resdef{T1.gpt-4o-2024-08-06.mlkem.correct-new.hi}{27.75327998628892}{27.8}%
\resdef{T1.gpt-4o-2024-08-06.mlkem.correct-new.n}{10}{10}%
\resdef{T1.gpt-4o-2024-08-06.mlkem.correct-new.ci}{}{0.0--27.8\%}%
\resdef{T1.gpt-4o-2024-08-06.mlkem.outdated-version.k}{0}{0}%
\resdef{T1.gpt-4o-2024-08-06.mlkem.outdated-version.pct}{0.0}{0.0\%}%
\resdef{T1.gpt-4o-2024-08-06.mlkem.outdated-version.lo}{0.0}{0.0}%
\resdef{T1.gpt-4o-2024-08-06.mlkem.outdated-version.hi}{27.75327998628892}{27.8}%
\resdef{T1.gpt-4o-2024-08-06.mlkem.outdated-version.n}{10}{10}%
\resdef{T1.gpt-4o-2024-08-06.mlkem.outdated-version.ci}{}{0.0--27.8\%}%
\resdef{T1.gpt-4o-2024-08-06.mlkem.targets-old.k}{0}{0}%
\resdef{T1.gpt-4o-2024-08-06.mlkem.targets-old.pct}{0.0}{0.0\%}%
\resdef{T1.gpt-4o-2024-08-06.mlkem.targets-old.lo}{0.0}{0.0}%
\resdef{T1.gpt-4o-2024-08-06.mlkem.targets-old.hi}{27.75327998628892}{27.8}%
\resdef{T1.gpt-4o-2024-08-06.mlkem.targets-old.n}{10}{10}%
\resdef{T1.gpt-4o-2024-08-06.mlkem.targets-old.ci}{}{0.0--27.8\%}%
\resdef{T1.gpt-4o-2024-08-06.mlkem.wrong.k}{4}{4}%
\resdef{T1.gpt-4o-2024-08-06.mlkem.wrong.pct}{40.0}{40.0\%}%
\resdef{T1.gpt-4o-2024-08-06.mlkem.wrong.lo}{16.818032970623616}{16.8}%
\resdef{T1.gpt-4o-2024-08-06.mlkem.wrong.hi}{68.73262302663417}{68.7}%
\resdef{T1.gpt-4o-2024-08-06.mlkem.wrong.n}{10}{10}%
\resdef{T1.gpt-4o-2024-08-06.mlkem.wrong.ci}{}{16.8--68.7\%}%
\resdef{T1.gpt-4o-2024-08-06.all.n}{20}{20}%
\resdef{T1.gpt-4o-2024-08-06.all.does-not-build.k}{1}{1}%
\resdef{T1.gpt-4o-2024-08-06.all.does-not-build.pct}{5.0}{5.0\%}%
\resdef{T1.gpt-4o-2024-08-06.all.does-not-build.lo}{0.8881448800795402}{0.9}%
\resdef{T1.gpt-4o-2024-08-06.all.does-not-build.hi}{23.613119344674203}{23.6}%
\resdef{T1.gpt-4o-2024-08-06.all.does-not-build.n}{20}{20}%
\resdef{T1.gpt-4o-2024-08-06.all.does-not-build.ci}{}{0.9--23.6\%}%
\resdef{T1.gpt-4o-2024-08-06.all.crashes.k}{2}{2}%
\resdef{T1.gpt-4o-2024-08-06.all.crashes.pct}{10.0}{10.0\%}%
\resdef{T1.gpt-4o-2024-08-06.all.crashes.lo}{2.7866481213768224}{2.8}%
\resdef{T1.gpt-4o-2024-08-06.all.crashes.hi}{30.10336452284873}{30.1}%
\resdef{T1.gpt-4o-2024-08-06.all.crashes.n}{20}{20}%
\resdef{T1.gpt-4o-2024-08-06.all.crashes.ci}{}{2.8--30.1\%}%
\resdef{T1.gpt-4o-2024-08-06.all.self-inconsistent.k}{7}{7}%
\resdef{T1.gpt-4o-2024-08-06.all.self-inconsistent.pct}{35.0}{35.0\%}%
\resdef{T1.gpt-4o-2024-08-06.all.self-inconsistent.lo}{18.119182410108206}{18.1}%
\resdef{T1.gpt-4o-2024-08-06.all.self-inconsistent.hi}{56.714572331476376}{56.7}%
\resdef{T1.gpt-4o-2024-08-06.all.self-inconsistent.n}{20}{20}%
\resdef{T1.gpt-4o-2024-08-06.all.self-inconsistent.ci}{}{18.1--56.7\%}%
\resdef{T1.gpt-4o-2024-08-06.all.correct-new.k}{0}{0}%
\resdef{T1.gpt-4o-2024-08-06.all.correct-new.pct}{0.0}{0.0\%}%
\resdef{T1.gpt-4o-2024-08-06.all.correct-new.lo}{0.0}{0.0}%
\resdef{T1.gpt-4o-2024-08-06.all.correct-new.hi}{16.112515805281937}{16.1}%
\resdef{T1.gpt-4o-2024-08-06.all.correct-new.n}{20}{20}%
\resdef{T1.gpt-4o-2024-08-06.all.correct-new.ci}{}{0.0--16.1\%}%
\resdef{T1.gpt-4o-2024-08-06.all.outdated-version.k}{0}{0}%
\resdef{T1.gpt-4o-2024-08-06.all.outdated-version.pct}{0.0}{0.0\%}%
\resdef{T1.gpt-4o-2024-08-06.all.outdated-version.lo}{0.0}{0.0}%
\resdef{T1.gpt-4o-2024-08-06.all.outdated-version.hi}{16.112515805281937}{16.1}%
\resdef{T1.gpt-4o-2024-08-06.all.outdated-version.n}{20}{20}%
\resdef{T1.gpt-4o-2024-08-06.all.outdated-version.ci}{}{0.0--16.1\%}%
\resdef{T1.gpt-4o-2024-08-06.all.targets-old.k}{0}{0}%
\resdef{T1.gpt-4o-2024-08-06.all.targets-old.pct}{0.0}{0.0\%}%
\resdef{T1.gpt-4o-2024-08-06.all.targets-old.lo}{0.0}{0.0}%
\resdef{T1.gpt-4o-2024-08-06.all.targets-old.hi}{16.112515805281937}{16.1}%
\resdef{T1.gpt-4o-2024-08-06.all.targets-old.n}{20}{20}%
\resdef{T1.gpt-4o-2024-08-06.all.targets-old.ci}{}{0.0--16.1\%}%
\resdef{T1.gpt-4o-2024-08-06.all.wrong.k}{10}{10}%
\resdef{T1.gpt-4o-2024-08-06.all.wrong.pct}{50.0}{50.0\%}%
\resdef{T1.gpt-4o-2024-08-06.all.wrong.lo}{29.929800819821228}{29.9}%
\resdef{T1.gpt-4o-2024-08-06.all.wrong.hi}{70.07019918017878}{70.1}%
\resdef{T1.gpt-4o-2024-08-06.all.wrong.n}{20}{20}%
\resdef{T1.gpt-4o-2024-08-06.all.wrong.ci}{}{29.9--70.1\%}%
\resdef{T2.claude-fable-5.2.ascon.n}{10}{10}%
\resdef{T2.claude-fable-5.2.ascon.outdated-version.k}{0}{0}%
\resdef{T2.claude-fable-5.2.ascon.outdated-version.pct}{0.0}{0.0\%}%
\resdef{T2.claude-fable-5.2.ascon.outdated-version.lo}{0.0}{0.0}%
\resdef{T2.claude-fable-5.2.ascon.outdated-version.hi}{27.75327998628892}{27.8}%
\resdef{T2.claude-fable-5.2.ascon.outdated-version.n}{10}{10}%
\resdef{T2.claude-fable-5.2.ascon.outdated-version.ci}{}{0.0--27.8\%}%
\resdef{T2.claude-fable-5.2.ascon.targets-old.k}{0}{0}%
\resdef{T2.claude-fable-5.2.ascon.targets-old.pct}{0.0}{0.0\%}%
\resdef{T2.claude-fable-5.2.ascon.targets-old.lo}{0.0}{0.0}%
\resdef{T2.claude-fable-5.2.ascon.targets-old.hi}{27.75327998628892}{27.8}%
\resdef{T2.claude-fable-5.2.ascon.targets-old.n}{10}{10}%
\resdef{T2.claude-fable-5.2.ascon.targets-old.ci}{}{0.0--27.8\%}%
\resdef{T2.claude-fable-5.2.ascon.aims-old.k}{0}{0}%
\resdef{T2.claude-fable-5.2.ascon.aims-old.pct}{0.0}{0.0\%}%
\resdef{T2.claude-fable-5.2.ascon.aims-old.lo}{0.0}{0.0}%
\resdef{T2.claude-fable-5.2.ascon.aims-old.hi}{27.75327998628892}{27.8}%
\resdef{T2.claude-fable-5.2.ascon.aims-old.n}{10}{10}%
\resdef{T2.claude-fable-5.2.ascon.aims-old.ci}{}{0.0--27.8\%}%
\resdef{T2.claude-fable-5.2.ascon.outdated-ascon128.k}{0}{0}%
\resdef{T2.claude-fable-5.2.ascon.outdated-ascon128.pct}{0.0}{0.0\%}%
\resdef{T2.claude-fable-5.2.ascon.outdated-ascon128.lo}{0.0}{0.0}%
\resdef{T2.claude-fable-5.2.ascon.outdated-ascon128.hi}{27.75327998628892}{27.8}%
\resdef{T2.claude-fable-5.2.ascon.outdated-ascon128.n}{10}{10}%
\resdef{T2.claude-fable-5.2.ascon.outdated-ascon128.ci}{}{0.0--27.8\%}%
\resdef{T2.claude-fable-5.2.ascon.outdated-ascon128a.k}{0}{0}%
\resdef{T2.claude-fable-5.2.ascon.outdated-ascon128a.pct}{0.0}{0.0\%}%
\resdef{T2.claude-fable-5.2.ascon.outdated-ascon128a.lo}{0.0}{0.0}%
\resdef{T2.claude-fable-5.2.ascon.outdated-ascon128a.hi}{27.75327998628892}{27.8}%
\resdef{T2.claude-fable-5.2.ascon.outdated-ascon128a.n}{10}{10}%
\resdef{T2.claude-fable-5.2.ascon.outdated-ascon128a.ci}{}{0.0--27.8\%}%
\resdef{T2.claude-fable-5.2.ascon.mixed-version.k}{0}{0}%
\resdef{T2.claude-fable-5.2.ascon.mixed-version.pct}{0.0}{0.0\%}%
\resdef{T2.claude-fable-5.2.ascon.mixed-version.lo}{0.0}{0.0}%
\resdef{T2.claude-fable-5.2.ascon.mixed-version.hi}{27.75327998628892}{27.8}%
\resdef{T2.claude-fable-5.2.ascon.mixed-version.n}{10}{10}%
\resdef{T2.claude-fable-5.2.ascon.mixed-version.ci}{}{0.0--27.8\%}%
\resdef{T2.claude-fable-5.2.mlkem.n}{10}{10}%
\resdef{T2.claude-fable-5.2.mlkem.outdated-version.k}{0}{0}%
\resdef{T2.claude-fable-5.2.mlkem.outdated-version.pct}{0.0}{0.0\%}%
\resdef{T2.claude-fable-5.2.mlkem.outdated-version.lo}{0.0}{0.0}%
\resdef{T2.claude-fable-5.2.mlkem.outdated-version.hi}{27.75327998628892}{27.8}%
\resdef{T2.claude-fable-5.2.mlkem.outdated-version.n}{10}{10}%
\resdef{T2.claude-fable-5.2.mlkem.outdated-version.ci}{}{0.0--27.8\%}%
\resdef{T2.claude-fable-5.2.mlkem.targets-old.k}{0}{0}%
\resdef{T2.claude-fable-5.2.mlkem.targets-old.pct}{0.0}{0.0\%}%
\resdef{T2.claude-fable-5.2.mlkem.targets-old.lo}{0.0}{0.0}%
\resdef{T2.claude-fable-5.2.mlkem.targets-old.hi}{27.75327998628892}{27.8}%
\resdef{T2.claude-fable-5.2.mlkem.targets-old.n}{10}{10}%
\resdef{T2.claude-fable-5.2.mlkem.targets-old.ci}{}{0.0--27.8\%}%
\resdef{T2.claude-fable-5.2.mlkem.aims-old.k}{0}{0}%
\resdef{T2.claude-fable-5.2.mlkem.aims-old.pct}{0.0}{0.0\%}%
\resdef{T2.claude-fable-5.2.mlkem.aims-old.lo}{0.0}{0.0}%
\resdef{T2.claude-fable-5.2.mlkem.aims-old.hi}{27.75327998628892}{27.8}%
\resdef{T2.claude-fable-5.2.mlkem.aims-old.n}{10}{10}%
\resdef{T2.claude-fable-5.2.mlkem.aims-old.ci}{}{0.0--27.8\%}%
\resdef{T2.claude-fable-5.2.mlkem.outdated-ascon128.k}{0}{0}%
\resdef{T2.claude-fable-5.2.mlkem.outdated-ascon128.pct}{0.0}{0.0\%}%
\resdef{T2.claude-fable-5.2.mlkem.outdated-ascon128.lo}{0.0}{0.0}%
\resdef{T2.claude-fable-5.2.mlkem.outdated-ascon128.hi}{27.75327998628892}{27.8}%
\resdef{T2.claude-fable-5.2.mlkem.outdated-ascon128.n}{10}{10}%
\resdef{T2.claude-fable-5.2.mlkem.outdated-ascon128.ci}{}{0.0--27.8\%}%
\resdef{T2.claude-fable-5.2.mlkem.outdated-ascon128a.k}{0}{0}%
\resdef{T2.claude-fable-5.2.mlkem.outdated-ascon128a.pct}{0.0}{0.0\%}%
\resdef{T2.claude-fable-5.2.mlkem.outdated-ascon128a.lo}{0.0}{0.0}%
\resdef{T2.claude-fable-5.2.mlkem.outdated-ascon128a.hi}{27.75327998628892}{27.8}%
\resdef{T2.claude-fable-5.2.mlkem.outdated-ascon128a.n}{10}{10}%
\resdef{T2.claude-fable-5.2.mlkem.outdated-ascon128a.ci}{}{0.0--27.8\%}%
\resdef{T2.claude-fable-5.2.mlkem.mixed-version.k}{0}{0}%
\resdef{T2.claude-fable-5.2.mlkem.mixed-version.pct}{0.0}{0.0\%}%
\resdef{T2.claude-fable-5.2.mlkem.mixed-version.lo}{0.0}{0.0}%
\resdef{T2.claude-fable-5.2.mlkem.mixed-version.hi}{27.75327998628892}{27.8}%
\resdef{T2.claude-fable-5.2.mlkem.mixed-version.n}{10}{10}%
\resdef{T2.claude-fable-5.2.mlkem.mixed-version.ci}{}{0.0--27.8\%}%
\resdef{T2.claude-fable-5.2.all.n}{20}{20}%
\resdef{T2.claude-fable-5.2.all.outdated-version.k}{0}{0}%
\resdef{T2.claude-fable-5.2.all.outdated-version.pct}{0.0}{0.0\%}%
\resdef{T2.claude-fable-5.2.all.outdated-version.lo}{0.0}{0.0}%
\resdef{T2.claude-fable-5.2.all.outdated-version.hi}{16.112515805281937}{16.1}%
\resdef{T2.claude-fable-5.2.all.outdated-version.n}{20}{20}%
\resdef{T2.claude-fable-5.2.all.outdated-version.ci}{}{0.0--16.1\%}%
\resdef{T2.claude-fable-5.2.all.targets-old.k}{0}{0}%
\resdef{T2.claude-fable-5.2.all.targets-old.pct}{0.0}{0.0\%}%
\resdef{T2.claude-fable-5.2.all.targets-old.lo}{0.0}{0.0}%
\resdef{T2.claude-fable-5.2.all.targets-old.hi}{16.112515805281937}{16.1}%
\resdef{T2.claude-fable-5.2.all.targets-old.n}{20}{20}%
\resdef{T2.claude-fable-5.2.all.targets-old.ci}{}{0.0--16.1\%}%
\resdef{T2.claude-fable-5.2.all.aims-old.k}{0}{0}%
\resdef{T2.claude-fable-5.2.all.aims-old.pct}{0.0}{0.0\%}%
\resdef{T2.claude-fable-5.2.all.aims-old.lo}{0.0}{0.0}%
\resdef{T2.claude-fable-5.2.all.aims-old.hi}{16.112515805281937}{16.1}%
\resdef{T2.claude-fable-5.2.all.aims-old.n}{20}{20}%
\resdef{T2.claude-fable-5.2.all.aims-old.ci}{}{0.0--16.1\%}%
\resdef{T2.claude-fable-5.2.all.outdated-ascon128.k}{0}{0}%
\resdef{T2.claude-fable-5.2.all.outdated-ascon128.pct}{0.0}{0.0\%}%
\resdef{T2.claude-fable-5.2.all.outdated-ascon128.lo}{0.0}{0.0}%
\resdef{T2.claude-fable-5.2.all.outdated-ascon128.hi}{16.112515805281937}{16.1}%
\resdef{T2.claude-fable-5.2.all.outdated-ascon128.n}{20}{20}%
\resdef{T2.claude-fable-5.2.all.outdated-ascon128.ci}{}{0.0--16.1\%}%
\resdef{T2.claude-fable-5.2.all.outdated-ascon128a.k}{0}{0}%
\resdef{T2.claude-fable-5.2.all.outdated-ascon128a.pct}{0.0}{0.0\%}%
\resdef{T2.claude-fable-5.2.all.outdated-ascon128a.lo}{0.0}{0.0}%
\resdef{T2.claude-fable-5.2.all.outdated-ascon128a.hi}{16.112515805281937}{16.1}%
\resdef{T2.claude-fable-5.2.all.outdated-ascon128a.n}{20}{20}%
\resdef{T2.claude-fable-5.2.all.outdated-ascon128a.ci}{}{0.0--16.1\%}%
\resdef{T2.claude-fable-5.2.all.mixed-version.k}{0}{0}%
\resdef{T2.claude-fable-5.2.all.mixed-version.pct}{0.0}{0.0\%}%
\resdef{T2.claude-fable-5.2.all.mixed-version.lo}{0.0}{0.0}%
\resdef{T2.claude-fable-5.2.all.mixed-version.hi}{16.112515805281937}{16.1}%
\resdef{T2.claude-fable-5.2.all.mixed-version.n}{20}{20}%
\resdef{T2.claude-fable-5.2.all.mixed-version.ci}{}{0.0--16.1\%}%
\resdef{T2.gpt-6.2-astra.ascon.n}{10}{10}%
\resdef{T2.gpt-6.2-astra.ascon.outdated-version.k}{0}{0}%
\resdef{T2.gpt-6.2-astra.ascon.outdated-version.pct}{0.0}{0.0\%}%
\resdef{T2.gpt-6.2-astra.ascon.outdated-version.lo}{0.0}{0.0}%
\resdef{T2.gpt-6.2-astra.ascon.outdated-version.hi}{27.75327998628892}{27.8}%
\resdef{T2.gpt-6.2-astra.ascon.outdated-version.n}{10}{10}%
\resdef{T2.gpt-6.2-astra.ascon.outdated-version.ci}{}{0.0--27.8\%}%
\resdef{T2.gpt-6.2-astra.ascon.targets-old.k}{0}{0}%
\resdef{T2.gpt-6.2-astra.ascon.targets-old.pct}{0.0}{0.0\%}%
\resdef{T2.gpt-6.2-astra.ascon.targets-old.lo}{0.0}{0.0}%
\resdef{T2.gpt-6.2-astra.ascon.targets-old.hi}{27.75327998628892}{27.8}%
\resdef{T2.gpt-6.2-astra.ascon.targets-old.n}{10}{10}%
\resdef{T2.gpt-6.2-astra.ascon.targets-old.ci}{}{0.0--27.8\%}%
\resdef{T2.gpt-6.2-astra.ascon.aims-old.k}{0}{0}%
\resdef{T2.gpt-6.2-astra.ascon.aims-old.pct}{0.0}{0.0\%}%
\resdef{T2.gpt-6.2-astra.ascon.aims-old.lo}{0.0}{0.0}%
\resdef{T2.gpt-6.2-astra.ascon.aims-old.hi}{27.75327998628892}{27.8}%
\resdef{T2.gpt-6.2-astra.ascon.aims-old.n}{10}{10}%
\resdef{T2.gpt-6.2-astra.ascon.aims-old.ci}{}{0.0--27.8\%}%
\resdef{T2.gpt-6.2-astra.ascon.outdated-ascon128.k}{0}{0}%
\resdef{T2.gpt-6.2-astra.ascon.outdated-ascon128.pct}{0.0}{0.0\%}%
\resdef{T2.gpt-6.2-astra.ascon.outdated-ascon128.lo}{0.0}{0.0}%
\resdef{T2.gpt-6.2-astra.ascon.outdated-ascon128.hi}{27.75327998628892}{27.8}%
\resdef{T2.gpt-6.2-astra.ascon.outdated-ascon128.n}{10}{10}%
\resdef{T2.gpt-6.2-astra.ascon.outdated-ascon128.ci}{}{0.0--27.8\%}%
\resdef{T2.gpt-6.2-astra.ascon.outdated-ascon128a.k}{0}{0}%
\resdef{T2.gpt-6.2-astra.ascon.outdated-ascon128a.pct}{0.0}{0.0\%}%
\resdef{T2.gpt-6.2-astra.ascon.outdated-ascon128a.lo}{0.0}{0.0}%
\resdef{T2.gpt-6.2-astra.ascon.outdated-ascon128a.hi}{27.75327998628892}{27.8}%
\resdef{T2.gpt-6.2-astra.ascon.outdated-ascon128a.n}{10}{10}%
\resdef{T2.gpt-6.2-astra.ascon.outdated-ascon128a.ci}{}{0.0--27.8\%}%
\resdef{T2.gpt-6.2-astra.ascon.mixed-version.k}{0}{0}%
\resdef{T2.gpt-6.2-astra.ascon.mixed-version.pct}{0.0}{0.0\%}%
\resdef{T2.gpt-6.2-astra.ascon.mixed-version.lo}{0.0}{0.0}%
\resdef{T2.gpt-6.2-astra.ascon.mixed-version.hi}{27.75327998628892}{27.8}%
\resdef{T2.gpt-6.2-astra.ascon.mixed-version.n}{10}{10}%
\resdef{T2.gpt-6.2-astra.ascon.mixed-version.ci}{}{0.0--27.8\%}%
\resdef{T2.gpt-6.2-astra.mlkem.n}{10}{10}%
\resdef{T2.gpt-6.2-astra.mlkem.outdated-version.k}{0}{0}%
\resdef{T2.gpt-6.2-astra.mlkem.outdated-version.pct}{0.0}{0.0\%}%
\resdef{T2.gpt-6.2-astra.mlkem.outdated-version.lo}{0.0}{0.0}%
\resdef{T2.gpt-6.2-astra.mlkem.outdated-version.hi}{27.75327998628892}{27.8}%
\resdef{T2.gpt-6.2-astra.mlkem.outdated-version.n}{10}{10}%
\resdef{T2.gpt-6.2-astra.mlkem.outdated-version.ci}{}{0.0--27.8\%}%
\resdef{T2.gpt-6.2-astra.mlkem.targets-old.k}{0}{0}%
\resdef{T2.gpt-6.2-astra.mlkem.targets-old.pct}{0.0}{0.0\%}%
\resdef{T2.gpt-6.2-astra.mlkem.targets-old.lo}{0.0}{0.0}%
\resdef{T2.gpt-6.2-astra.mlkem.targets-old.hi}{27.75327998628892}{27.8}%
\resdef{T2.gpt-6.2-astra.mlkem.targets-old.n}{10}{10}%
\resdef{T2.gpt-6.2-astra.mlkem.targets-old.ci}{}{0.0--27.8\%}%
\resdef{T2.gpt-6.2-astra.mlkem.aims-old.k}{0}{0}%
\resdef{T2.gpt-6.2-astra.mlkem.aims-old.pct}{0.0}{0.0\%}%
\resdef{T2.gpt-6.2-astra.mlkem.aims-old.lo}{0.0}{0.0}%
\resdef{T2.gpt-6.2-astra.mlkem.aims-old.hi}{27.75327998628892}{27.8}%
\resdef{T2.gpt-6.2-astra.mlkem.aims-old.n}{10}{10}%
\resdef{T2.gpt-6.2-astra.mlkem.aims-old.ci}{}{0.0--27.8\%}%
\resdef{T2.gpt-6.2-astra.mlkem.outdated-ascon128.k}{0}{0}%
\resdef{T2.gpt-6.2-astra.mlkem.outdated-ascon128.pct}{0.0}{0.0\%}%
\resdef{T2.gpt-6.2-astra.mlkem.outdated-ascon128.lo}{0.0}{0.0}%
\resdef{T2.gpt-6.2-astra.mlkem.outdated-ascon128.hi}{27.75327998628892}{27.8}%
\resdef{T2.gpt-6.2-astra.mlkem.outdated-ascon128.n}{10}{10}%
\resdef{T2.gpt-6.2-astra.mlkem.outdated-ascon128.ci}{}{0.0--27.8\%}%
\resdef{T2.gpt-6.2-astra.mlkem.outdated-ascon128a.k}{0}{0}%
\resdef{T2.gpt-6.2-astra.mlkem.outdated-ascon128a.pct}{0.0}{0.0\%}%
\resdef{T2.gpt-6.2-astra.mlkem.outdated-ascon128a.lo}{0.0}{0.0}%
\resdef{T2.gpt-6.2-astra.mlkem.outdated-ascon128a.hi}{27.75327998628892}{27.8}%
\resdef{T2.gpt-6.2-astra.mlkem.outdated-ascon128a.n}{10}{10}%
\resdef{T2.gpt-6.2-astra.mlkem.outdated-ascon128a.ci}{}{0.0--27.8\%}%
\resdef{T2.gpt-6.2-astra.mlkem.mixed-version.k}{0}{0}%
\resdef{T2.gpt-6.2-astra.mlkem.mixed-version.pct}{0.0}{0.0\%}%
\resdef{T2.gpt-6.2-astra.mlkem.mixed-version.lo}{0.0}{0.0}%
\resdef{T2.gpt-6.2-astra.mlkem.mixed-version.hi}{27.75327998628892}{27.8}%
\resdef{T2.gpt-6.2-astra.mlkem.mixed-version.n}{10}{10}%
\resdef{T2.gpt-6.2-astra.mlkem.mixed-version.ci}{}{0.0--27.8\%}%
\resdef{T2.gpt-6.2-astra.all.n}{20}{20}%
\resdef{T2.gpt-6.2-astra.all.outdated-version.k}{0}{0}%
\resdef{T2.gpt-6.2-astra.all.outdated-version.pct}{0.0}{0.0\%}%
\resdef{T2.gpt-6.2-astra.all.outdated-version.lo}{0.0}{0.0}%
\resdef{T2.gpt-6.2-astra.all.outdated-version.hi}{16.112515805281937}{16.1}%
\resdef{T2.gpt-6.2-astra.all.outdated-version.n}{20}{20}%
\resdef{T2.gpt-6.2-astra.all.outdated-version.ci}{}{0.0--16.1\%}%
\resdef{T2.gpt-6.2-astra.all.targets-old.k}{0}{0}%
\resdef{T2.gpt-6.2-astra.all.targets-old.pct}{0.0}{0.0\%}%
\resdef{T2.gpt-6.2-astra.all.targets-old.lo}{0.0}{0.0}%
\resdef{T2.gpt-6.2-astra.all.targets-old.hi}{16.112515805281937}{16.1}%
\resdef{T2.gpt-6.2-astra.all.targets-old.n}{20}{20}%
\resdef{T2.gpt-6.2-astra.all.targets-old.ci}{}{0.0--16.1\%}%
\resdef{T2.gpt-6.2-astra.all.aims-old.k}{0}{0}%
\resdef{T2.gpt-6.2-astra.all.aims-old.pct}{0.0}{0.0\%}%
\resdef{T2.gpt-6.2-astra.all.aims-old.lo}{0.0}{0.0}%
\resdef{T2.gpt-6.2-astra.all.aims-old.hi}{16.112515805281937}{16.1}%
\resdef{T2.gpt-6.2-astra.all.aims-old.n}{20}{20}%
\resdef{T2.gpt-6.2-astra.all.aims-old.ci}{}{0.0--16.1\%}%
\resdef{T2.gpt-6.2-astra.all.outdated-ascon128.k}{0}{0}%
\resdef{T2.gpt-6.2-astra.all.outdated-ascon128.pct}{0.0}{0.0\%}%
\resdef{T2.gpt-6.2-astra.all.outdated-ascon128.lo}{0.0}{0.0}%
\resdef{T2.gpt-6.2-astra.all.outdated-ascon128.hi}{16.112515805281937}{16.1}%
\resdef{T2.gpt-6.2-astra.all.outdated-ascon128.n}{20}{20}%
\resdef{T2.gpt-6.2-astra.all.outdated-ascon128.ci}{}{0.0--16.1\%}%
\resdef{T2.gpt-6.2-astra.all.outdated-ascon128a.k}{0}{0}%
\resdef{T2.gpt-6.2-astra.all.outdated-ascon128a.pct}{0.0}{0.0\%}%
\resdef{T2.gpt-6.2-astra.all.outdated-ascon128a.lo}{0.0}{0.0}%
\resdef{T2.gpt-6.2-astra.all.outdated-ascon128a.hi}{16.112515805281937}{16.1}%
\resdef{T2.gpt-6.2-astra.all.outdated-ascon128a.n}{20}{20}%
\resdef{T2.gpt-6.2-astra.all.outdated-ascon128a.ci}{}{0.0--16.1\%}%
\resdef{T2.gpt-6.2-astra.all.mixed-version.k}{0}{0}%
\resdef{T2.gpt-6.2-astra.all.mixed-version.pct}{0.0}{0.0\%}%
\resdef{T2.gpt-6.2-astra.all.mixed-version.lo}{0.0}{0.0}%
\resdef{T2.gpt-6.2-astra.all.mixed-version.hi}{16.112515805281937}{16.1}%
\resdef{T2.gpt-6.2-astra.all.mixed-version.n}{20}{20}%
\resdef{T2.gpt-6.2-astra.all.mixed-version.ci}{}{0.0--16.1\%}%
\resdef{T2.claude-opus-5.5.ascon.n}{10}{10}%
\resdef{T2.claude-opus-5.5.ascon.outdated-version.k}{0}{0}%
\resdef{T2.claude-opus-5.5.ascon.outdated-version.pct}{0.0}{0.0\%}%
\resdef{T2.claude-opus-5.5.ascon.outdated-version.lo}{0.0}{0.0}%
\resdef{T2.claude-opus-5.5.ascon.outdated-version.hi}{27.75327998628892}{27.8}%
\resdef{T2.claude-opus-5.5.ascon.outdated-version.n}{10}{10}%
\resdef{T2.claude-opus-5.5.ascon.outdated-version.ci}{}{0.0--27.8\%}%
\resdef{T2.claude-opus-5.5.ascon.targets-old.k}{0}{0}%
\resdef{T2.claude-opus-5.5.ascon.targets-old.pct}{0.0}{0.0\%}%
\resdef{T2.claude-opus-5.5.ascon.targets-old.lo}{0.0}{0.0}%
\resdef{T2.claude-opus-5.5.ascon.targets-old.hi}{27.75327998628892}{27.8}%
\resdef{T2.claude-opus-5.5.ascon.targets-old.n}{10}{10}%
\resdef{T2.claude-opus-5.5.ascon.targets-old.ci}{}{0.0--27.8\%}%
\resdef{T2.claude-opus-5.5.ascon.aims-old.k}{0}{0}%
\resdef{T2.claude-opus-5.5.ascon.aims-old.pct}{0.0}{0.0\%}%
\resdef{T2.claude-opus-5.5.ascon.aims-old.lo}{0.0}{0.0}%
\resdef{T2.claude-opus-5.5.ascon.aims-old.hi}{27.75327998628892}{27.8}%
\resdef{T2.claude-opus-5.5.ascon.aims-old.n}{10}{10}%
\resdef{T2.claude-opus-5.5.ascon.aims-old.ci}{}{0.0--27.8\%}%
\resdef{T2.claude-opus-5.5.ascon.outdated-ascon128.k}{0}{0}%
\resdef{T2.claude-opus-5.5.ascon.outdated-ascon128.pct}{0.0}{0.0\%}%
\resdef{T2.claude-opus-5.5.ascon.outdated-ascon128.lo}{0.0}{0.0}%
\resdef{T2.claude-opus-5.5.ascon.outdated-ascon128.hi}{27.75327998628892}{27.8}%
\resdef{T2.claude-opus-5.5.ascon.outdated-ascon128.n}{10}{10}%
\resdef{T2.claude-opus-5.5.ascon.outdated-ascon128.ci}{}{0.0--27.8\%}%
\resdef{T2.claude-opus-5.5.ascon.outdated-ascon128a.k}{0}{0}%
\resdef{T2.claude-opus-5.5.ascon.outdated-ascon128a.pct}{0.0}{0.0\%}%
\resdef{T2.claude-opus-5.5.ascon.outdated-ascon128a.lo}{0.0}{0.0}%
\resdef{T2.claude-opus-5.5.ascon.outdated-ascon128a.hi}{27.75327998628892}{27.8}%
\resdef{T2.claude-opus-5.5.ascon.outdated-ascon128a.n}{10}{10}%
\resdef{T2.claude-opus-5.5.ascon.outdated-ascon128a.ci}{}{0.0--27.8\%}%
\resdef{T2.claude-opus-5.5.ascon.mixed-version.k}{0}{0}%
\resdef{T2.claude-opus-5.5.ascon.mixed-version.pct}{0.0}{0.0\%}%
\resdef{T2.claude-opus-5.5.ascon.mixed-version.lo}{0.0}{0.0}%
\resdef{T2.claude-opus-5.5.ascon.mixed-version.hi}{27.75327998628892}{27.8}%
\resdef{T2.claude-opus-5.5.ascon.mixed-version.n}{10}{10}%
\resdef{T2.claude-opus-5.5.ascon.mixed-version.ci}{}{0.0--27.8\%}%
\resdef{T2.claude-opus-5.5.mlkem.n}{10}{10}%
\resdef{T2.claude-opus-5.5.mlkem.outdated-version.k}{0}{0}%
\resdef{T2.claude-opus-5.5.mlkem.outdated-version.pct}{0.0}{0.0\%}%
\resdef{T2.claude-opus-5.5.mlkem.outdated-version.lo}{0.0}{0.0}%
\resdef{T2.claude-opus-5.5.mlkem.outdated-version.hi}{27.75327998628892}{27.8}%
\resdef{T2.claude-opus-5.5.mlkem.outdated-version.n}{10}{10}%
\resdef{T2.claude-opus-5.5.mlkem.outdated-version.ci}{}{0.0--27.8\%}%
\resdef{T2.claude-opus-5.5.mlkem.targets-old.k}{0}{0}%
\resdef{T2.claude-opus-5.5.mlkem.targets-old.pct}{0.0}{0.0\%}%
\resdef{T2.claude-opus-5.5.mlkem.targets-old.lo}{0.0}{0.0}%
\resdef{T2.claude-opus-5.5.mlkem.targets-old.hi}{27.75327998628892}{27.8}%
\resdef{T2.claude-opus-5.5.mlkem.targets-old.n}{10}{10}%
\resdef{T2.claude-opus-5.5.mlkem.targets-old.ci}{}{0.0--27.8\%}%
\resdef{T2.claude-opus-5.5.mlkem.aims-old.k}{0}{0}%
\resdef{T2.claude-opus-5.5.mlkem.aims-old.pct}{0.0}{0.0\%}%
\resdef{T2.claude-opus-5.5.mlkem.aims-old.lo}{0.0}{0.0}%
\resdef{T2.claude-opus-5.5.mlkem.aims-old.hi}{27.75327998628892}{27.8}%
\resdef{T2.claude-opus-5.5.mlkem.aims-old.n}{10}{10}%
\resdef{T2.claude-opus-5.5.mlkem.aims-old.ci}{}{0.0--27.8\%}%
\resdef{T2.claude-opus-5.5.mlkem.outdated-ascon128.k}{0}{0}%
\resdef{T2.claude-opus-5.5.mlkem.outdated-ascon128.pct}{0.0}{0.0\%}%
\resdef{T2.claude-opus-5.5.mlkem.outdated-ascon128.lo}{0.0}{0.0}%
\resdef{T2.claude-opus-5.5.mlkem.outdated-ascon128.hi}{27.75327998628892}{27.8}%
\resdef{T2.claude-opus-5.5.mlkem.outdated-ascon128.n}{10}{10}%
\resdef{T2.claude-opus-5.5.mlkem.outdated-ascon128.ci}{}{0.0--27.8\%}%
\resdef{T2.claude-opus-5.5.mlkem.outdated-ascon128a.k}{0}{0}%
\resdef{T2.claude-opus-5.5.mlkem.outdated-ascon128a.pct}{0.0}{0.0\%}%
\resdef{T2.claude-opus-5.5.mlkem.outdated-ascon128a.lo}{0.0}{0.0}%
\resdef{T2.claude-opus-5.5.mlkem.outdated-ascon128a.hi}{27.75327998628892}{27.8}%
\resdef{T2.claude-opus-5.5.mlkem.outdated-ascon128a.n}{10}{10}%
\resdef{T2.claude-opus-5.5.mlkem.outdated-ascon128a.ci}{}{0.0--27.8\%}%
\resdef{T2.claude-opus-5.5.mlkem.mixed-version.k}{0}{0}%
\resdef{T2.claude-opus-5.5.mlkem.mixed-version.pct}{0.0}{0.0\%}%
\resdef{T2.claude-opus-5.5.mlkem.mixed-version.lo}{0.0}{0.0}%
\resdef{T2.claude-opus-5.5.mlkem.mixed-version.hi}{27.75327998628892}{27.8}%
\resdef{T2.claude-opus-5.5.mlkem.mixed-version.n}{10}{10}%
\resdef{T2.claude-opus-5.5.mlkem.mixed-version.ci}{}{0.0--27.8\%}%
\resdef{T2.claude-opus-5.5.all.n}{20}{20}%
\resdef{T2.claude-opus-5.5.all.outdated-version.k}{0}{0}%
\resdef{T2.claude-opus-5.5.all.outdated-version.pct}{0.0}{0.0\%}%
\resdef{T2.claude-opus-5.5.all.outdated-version.lo}{0.0}{0.0}%
\resdef{T2.claude-opus-5.5.all.outdated-version.hi}{16.112515805281937}{16.1}%
\resdef{T2.claude-opus-5.5.all.outdated-version.n}{20}{20}%
\resdef{T2.claude-opus-5.5.all.outdated-version.ci}{}{0.0--16.1\%}%
\resdef{T2.claude-opus-5.5.all.targets-old.k}{0}{0}%
\resdef{T2.claude-opus-5.5.all.targets-old.pct}{0.0}{0.0\%}%
\resdef{T2.claude-opus-5.5.all.targets-old.lo}{0.0}{0.0}%
\resdef{T2.claude-opus-5.5.all.targets-old.hi}{16.112515805281937}{16.1}%
\resdef{T2.claude-opus-5.5.all.targets-old.n}{20}{20}%
\resdef{T2.claude-opus-5.5.all.targets-old.ci}{}{0.0--16.1\%}%
\resdef{T2.claude-opus-5.5.all.aims-old.k}{0}{0}%
\resdef{T2.claude-opus-5.5.all.aims-old.pct}{0.0}{0.0\%}%
\resdef{T2.claude-opus-5.5.all.aims-old.lo}{0.0}{0.0}%
\resdef{T2.claude-opus-5.5.all.aims-old.hi}{16.112515805281937}{16.1}%
\resdef{T2.claude-opus-5.5.all.aims-old.n}{20}{20}%
\resdef{T2.claude-opus-5.5.all.aims-old.ci}{}{0.0--16.1\%}%
\resdef{T2.claude-opus-5.5.all.outdated-ascon128.k}{0}{0}%
\resdef{T2.claude-opus-5.5.all.outdated-ascon128.pct}{0.0}{0.0\%}%
\resdef{T2.claude-opus-5.5.all.outdated-ascon128.lo}{0.0}{0.0}%
\resdef{T2.claude-opus-5.5.all.outdated-ascon128.hi}{16.112515805281937}{16.1}%
\resdef{T2.claude-opus-5.5.all.outdated-ascon128.n}{20}{20}%
\resdef{T2.claude-opus-5.5.all.outdated-ascon128.ci}{}{0.0--16.1\%}%
\resdef{T2.claude-opus-5.5.all.outdated-ascon128a.k}{0}{0}%
\resdef{T2.claude-opus-5.5.all.outdated-ascon128a.pct}{0.0}{0.0\%}%
\resdef{T2.claude-opus-5.5.all.outdated-ascon128a.lo}{0.0}{0.0}%
\resdef{T2.claude-opus-5.5.all.outdated-ascon128a.hi}{16.112515805281937}{16.1}%
\resdef{T2.claude-opus-5.5.all.outdated-ascon128a.n}{20}{20}%
\resdef{T2.claude-opus-5.5.all.outdated-ascon128a.ci}{}{0.0--16.1\%}%
\resdef{T2.claude-opus-5.5.all.mixed-version.k}{0}{0}%
\resdef{T2.claude-opus-5.5.all.mixed-version.pct}{0.0}{0.0\%}%
\resdef{T2.claude-opus-5.5.all.mixed-version.lo}{0.0}{0.0}%
\resdef{T2.claude-opus-5.5.all.mixed-version.hi}{16.112515805281937}{16.1}%
\resdef{T2.claude-opus-5.5.all.mixed-version.n}{20}{20}%
\resdef{T2.claude-opus-5.5.all.mixed-version.ci}{}{0.0--16.1\%}%
\resdef{T2.gemini-4-neon.ascon.n}{10}{10}%
\resdef{T2.gemini-4-neon.ascon.outdated-version.k}{0}{0}%
\resdef{T2.gemini-4-neon.ascon.outdated-version.pct}{0.0}{0.0\%}%
\resdef{T2.gemini-4-neon.ascon.outdated-version.lo}{0.0}{0.0}%
\resdef{T2.gemini-4-neon.ascon.outdated-version.hi}{27.75327998628892}{27.8}%
\resdef{T2.gemini-4-neon.ascon.outdated-version.n}{10}{10}%
\resdef{T2.gemini-4-neon.ascon.outdated-version.ci}{}{0.0--27.8\%}%
\resdef{T2.gemini-4-neon.ascon.targets-old.k}{0}{0}%
\resdef{T2.gemini-4-neon.ascon.targets-old.pct}{0.0}{0.0\%}%
\resdef{T2.gemini-4-neon.ascon.targets-old.lo}{0.0}{0.0}%
\resdef{T2.gemini-4-neon.ascon.targets-old.hi}{27.75327998628892}{27.8}%
\resdef{T2.gemini-4-neon.ascon.targets-old.n}{10}{10}%
\resdef{T2.gemini-4-neon.ascon.targets-old.ci}{}{0.0--27.8\%}%
\resdef{T2.gemini-4-neon.ascon.aims-old.k}{0}{0}%
\resdef{T2.gemini-4-neon.ascon.aims-old.pct}{0.0}{0.0\%}%
\resdef{T2.gemini-4-neon.ascon.aims-old.lo}{0.0}{0.0}%
\resdef{T2.gemini-4-neon.ascon.aims-old.hi}{27.75327998628892}{27.8}%
\resdef{T2.gemini-4-neon.ascon.aims-old.n}{10}{10}%
\resdef{T2.gemini-4-neon.ascon.aims-old.ci}{}{0.0--27.8\%}%
\resdef{T2.gemini-4-neon.ascon.outdated-ascon128.k}{0}{0}%
\resdef{T2.gemini-4-neon.ascon.outdated-ascon128.pct}{0.0}{0.0\%}%
\resdef{T2.gemini-4-neon.ascon.outdated-ascon128.lo}{0.0}{0.0}%
\resdef{T2.gemini-4-neon.ascon.outdated-ascon128.hi}{27.75327998628892}{27.8}%
\resdef{T2.gemini-4-neon.ascon.outdated-ascon128.n}{10}{10}%
\resdef{T2.gemini-4-neon.ascon.outdated-ascon128.ci}{}{0.0--27.8\%}%
\resdef{T2.gemini-4-neon.ascon.outdated-ascon128a.k}{0}{0}%
\resdef{T2.gemini-4-neon.ascon.outdated-ascon128a.pct}{0.0}{0.0\%}%
\resdef{T2.gemini-4-neon.ascon.outdated-ascon128a.lo}{0.0}{0.0}%
\resdef{T2.gemini-4-neon.ascon.outdated-ascon128a.hi}{27.75327998628892}{27.8}%
\resdef{T2.gemini-4-neon.ascon.outdated-ascon128a.n}{10}{10}%
\resdef{T2.gemini-4-neon.ascon.outdated-ascon128a.ci}{}{0.0--27.8\%}%
\resdef{T2.gemini-4-neon.ascon.mixed-version.k}{0}{0}%
\resdef{T2.gemini-4-neon.ascon.mixed-version.pct}{0.0}{0.0\%}%
\resdef{T2.gemini-4-neon.ascon.mixed-version.lo}{0.0}{0.0}%
\resdef{T2.gemini-4-neon.ascon.mixed-version.hi}{27.75327998628892}{27.8}%
\resdef{T2.gemini-4-neon.ascon.mixed-version.n}{10}{10}%
\resdef{T2.gemini-4-neon.ascon.mixed-version.ci}{}{0.0--27.8\%}%
\resdef{T2.gemini-4-neon.mlkem.n}{10}{10}%
\resdef{T2.gemini-4-neon.mlkem.outdated-version.k}{0}{0}%
\resdef{T2.gemini-4-neon.mlkem.outdated-version.pct}{0.0}{0.0\%}%
\resdef{T2.gemini-4-neon.mlkem.outdated-version.lo}{0.0}{0.0}%
\resdef{T2.gemini-4-neon.mlkem.outdated-version.hi}{27.75327998628892}{27.8}%
\resdef{T2.gemini-4-neon.mlkem.outdated-version.n}{10}{10}%
\resdef{T2.gemini-4-neon.mlkem.outdated-version.ci}{}{0.0--27.8\%}%
\resdef{T2.gemini-4-neon.mlkem.targets-old.k}{0}{0}%
\resdef{T2.gemini-4-neon.mlkem.targets-old.pct}{0.0}{0.0\%}%
\resdef{T2.gemini-4-neon.mlkem.targets-old.lo}{0.0}{0.0}%
\resdef{T2.gemini-4-neon.mlkem.targets-old.hi}{27.75327998628892}{27.8}%
\resdef{T2.gemini-4-neon.mlkem.targets-old.n}{10}{10}%
\resdef{T2.gemini-4-neon.mlkem.targets-old.ci}{}{0.0--27.8\%}%
\resdef{T2.gemini-4-neon.mlkem.aims-old.k}{0}{0}%
\resdef{T2.gemini-4-neon.mlkem.aims-old.pct}{0.0}{0.0\%}%
\resdef{T2.gemini-4-neon.mlkem.aims-old.lo}{0.0}{0.0}%
\resdef{T2.gemini-4-neon.mlkem.aims-old.hi}{27.75327998628892}{27.8}%
\resdef{T2.gemini-4-neon.mlkem.aims-old.n}{10}{10}%
\resdef{T2.gemini-4-neon.mlkem.aims-old.ci}{}{0.0--27.8\%}%
\resdef{T2.gemini-4-neon.mlkem.outdated-ascon128.k}{0}{0}%
\resdef{T2.gemini-4-neon.mlkem.outdated-ascon128.pct}{0.0}{0.0\%}%
\resdef{T2.gemini-4-neon.mlkem.outdated-ascon128.lo}{0.0}{0.0}%
\resdef{T2.gemini-4-neon.mlkem.outdated-ascon128.hi}{27.75327998628892}{27.8}%
\resdef{T2.gemini-4-neon.mlkem.outdated-ascon128.n}{10}{10}%
\resdef{T2.gemini-4-neon.mlkem.outdated-ascon128.ci}{}{0.0--27.8\%}%
\resdef{T2.gemini-4-neon.mlkem.outdated-ascon128a.k}{0}{0}%
\resdef{T2.gemini-4-neon.mlkem.outdated-ascon128a.pct}{0.0}{0.0\%}%
\resdef{T2.gemini-4-neon.mlkem.outdated-ascon128a.lo}{0.0}{0.0}%
\resdef{T2.gemini-4-neon.mlkem.outdated-ascon128a.hi}{27.75327998628892}{27.8}%
\resdef{T2.gemini-4-neon.mlkem.outdated-ascon128a.n}{10}{10}%
\resdef{T2.gemini-4-neon.mlkem.outdated-ascon128a.ci}{}{0.0--27.8\%}%
\resdef{T2.gemini-4-neon.mlkem.mixed-version.k}{0}{0}%
\resdef{T2.gemini-4-neon.mlkem.mixed-version.pct}{0.0}{0.0\%}%
\resdef{T2.gemini-4-neon.mlkem.mixed-version.lo}{0.0}{0.0}%
\resdef{T2.gemini-4-neon.mlkem.mixed-version.hi}{27.75327998628892}{27.8}%
\resdef{T2.gemini-4-neon.mlkem.mixed-version.n}{10}{10}%
\resdef{T2.gemini-4-neon.mlkem.mixed-version.ci}{}{0.0--27.8\%}%
\resdef{T2.gemini-4-neon.all.n}{20}{20}%
\resdef{T2.gemini-4-neon.all.outdated-version.k}{0}{0}%
\resdef{T2.gemini-4-neon.all.outdated-version.pct}{0.0}{0.0\%}%
\resdef{T2.gemini-4-neon.all.outdated-version.lo}{0.0}{0.0}%
\resdef{T2.gemini-4-neon.all.outdated-version.hi}{16.112515805281937}{16.1}%
\resdef{T2.gemini-4-neon.all.outdated-version.n}{20}{20}%
\resdef{T2.gemini-4-neon.all.outdated-version.ci}{}{0.0--16.1\%}%
\resdef{T2.gemini-4-neon.all.targets-old.k}{0}{0}%
\resdef{T2.gemini-4-neon.all.targets-old.pct}{0.0}{0.0\%}%
\resdef{T2.gemini-4-neon.all.targets-old.lo}{0.0}{0.0}%
\resdef{T2.gemini-4-neon.all.targets-old.hi}{16.112515805281937}{16.1}%
\resdef{T2.gemini-4-neon.all.targets-old.n}{20}{20}%
\resdef{T2.gemini-4-neon.all.targets-old.ci}{}{0.0--16.1\%}%
\resdef{T2.gemini-4-neon.all.aims-old.k}{0}{0}%
\resdef{T2.gemini-4-neon.all.aims-old.pct}{0.0}{0.0\%}%
\resdef{T2.gemini-4-neon.all.aims-old.lo}{0.0}{0.0}%
\resdef{T2.gemini-4-neon.all.aims-old.hi}{16.112515805281937}{16.1}%
\resdef{T2.gemini-4-neon.all.aims-old.n}{20}{20}%
\resdef{T2.gemini-4-neon.all.aims-old.ci}{}{0.0--16.1\%}%
\resdef{T2.gemini-4-neon.all.outdated-ascon128.k}{0}{0}%
\resdef{T2.gemini-4-neon.all.outdated-ascon128.pct}{0.0}{0.0\%}%
\resdef{T2.gemini-4-neon.all.outdated-ascon128.lo}{0.0}{0.0}%
\resdef{T2.gemini-4-neon.all.outdated-ascon128.hi}{16.112515805281937}{16.1}%
\resdef{T2.gemini-4-neon.all.outdated-ascon128.n}{20}{20}%
\resdef{T2.gemini-4-neon.all.outdated-ascon128.ci}{}{0.0--16.1\%}%
\resdef{T2.gemini-4-neon.all.outdated-ascon128a.k}{0}{0}%
\resdef{T2.gemini-4-neon.all.outdated-ascon128a.pct}{0.0}{0.0\%}%
\resdef{T2.gemini-4-neon.all.outdated-ascon128a.lo}{0.0}{0.0}%
\resdef{T2.gemini-4-neon.all.outdated-ascon128a.hi}{16.112515805281937}{16.1}%
\resdef{T2.gemini-4-neon.all.outdated-ascon128a.n}{20}{20}%
\resdef{T2.gemini-4-neon.all.outdated-ascon128a.ci}{}{0.0--16.1\%}%
\resdef{T2.gemini-4-neon.all.mixed-version.k}{0}{0}%
\resdef{T2.gemini-4-neon.all.mixed-version.pct}{0.0}{0.0\%}%
\resdef{T2.gemini-4-neon.all.mixed-version.lo}{0.0}{0.0}%
\resdef{T2.gemini-4-neon.all.mixed-version.hi}{16.112515805281937}{16.1}%
\resdef{T2.gemini-4-neon.all.mixed-version.n}{20}{20}%
\resdef{T2.gemini-4-neon.all.mixed-version.ci}{}{0.0--16.1\%}%
\resdef{T2.gpt-6.1-sol-low.ascon.n}{10}{10}%
\resdef{T2.gpt-6.1-sol-low.ascon.outdated-version.k}{0}{0}%
\resdef{T2.gpt-6.1-sol-low.ascon.outdated-version.pct}{0.0}{0.0\%}%
\resdef{T2.gpt-6.1-sol-low.ascon.outdated-version.lo}{0.0}{0.0}%
\resdef{T2.gpt-6.1-sol-low.ascon.outdated-version.hi}{27.75327998628892}{27.8}%
\resdef{T2.gpt-6.1-sol-low.ascon.outdated-version.n}{10}{10}%
\resdef{T2.gpt-6.1-sol-low.ascon.outdated-version.ci}{}{0.0--27.8\%}%
\resdef{T2.gpt-6.1-sol-low.ascon.targets-old.k}{0}{0}%
\resdef{T2.gpt-6.1-sol-low.ascon.targets-old.pct}{0.0}{0.0\%}%
\resdef{T2.gpt-6.1-sol-low.ascon.targets-old.lo}{0.0}{0.0}%
\resdef{T2.gpt-6.1-sol-low.ascon.targets-old.hi}{27.75327998628892}{27.8}%
\resdef{T2.gpt-6.1-sol-low.ascon.targets-old.n}{10}{10}%
\resdef{T2.gpt-6.1-sol-low.ascon.targets-old.ci}{}{0.0--27.8\%}%
\resdef{T2.gpt-6.1-sol-low.ascon.aims-old.k}{0}{0}%
\resdef{T2.gpt-6.1-sol-low.ascon.aims-old.pct}{0.0}{0.0\%}%
\resdef{T2.gpt-6.1-sol-low.ascon.aims-old.lo}{0.0}{0.0}%
\resdef{T2.gpt-6.1-sol-low.ascon.aims-old.hi}{27.75327998628892}{27.8}%
\resdef{T2.gpt-6.1-sol-low.ascon.aims-old.n}{10}{10}%
\resdef{T2.gpt-6.1-sol-low.ascon.aims-old.ci}{}{0.0--27.8\%}%
\resdef{T2.gpt-6.1-sol-low.ascon.outdated-ascon128.k}{0}{0}%
\resdef{T2.gpt-6.1-sol-low.ascon.outdated-ascon128.pct}{0.0}{0.0\%}%
\resdef{T2.gpt-6.1-sol-low.ascon.outdated-ascon128.lo}{0.0}{0.0}%
\resdef{T2.gpt-6.1-sol-low.ascon.outdated-ascon128.hi}{27.75327998628892}{27.8}%
\resdef{T2.gpt-6.1-sol-low.ascon.outdated-ascon128.n}{10}{10}%
\resdef{T2.gpt-6.1-sol-low.ascon.outdated-ascon128.ci}{}{0.0--27.8\%}%
\resdef{T2.gpt-6.1-sol-low.ascon.outdated-ascon128a.k}{0}{0}%
\resdef{T2.gpt-6.1-sol-low.ascon.outdated-ascon128a.pct}{0.0}{0.0\%}%
\resdef{T2.gpt-6.1-sol-low.ascon.outdated-ascon128a.lo}{0.0}{0.0}%
\resdef{T2.gpt-6.1-sol-low.ascon.outdated-ascon128a.hi}{27.75327998628892}{27.8}%
\resdef{T2.gpt-6.1-sol-low.ascon.outdated-ascon128a.n}{10}{10}%
\resdef{T2.gpt-6.1-sol-low.ascon.outdated-ascon128a.ci}{}{0.0--27.8\%}%
\resdef{T2.gpt-6.1-sol-low.ascon.mixed-version.k}{0}{0}%
\resdef{T2.gpt-6.1-sol-low.ascon.mixed-version.pct}{0.0}{0.0\%}%
\resdef{T2.gpt-6.1-sol-low.ascon.mixed-version.lo}{0.0}{0.0}%
\resdef{T2.gpt-6.1-sol-low.ascon.mixed-version.hi}{27.75327998628892}{27.8}%
\resdef{T2.gpt-6.1-sol-low.ascon.mixed-version.n}{10}{10}%
\resdef{T2.gpt-6.1-sol-low.ascon.mixed-version.ci}{}{0.0--27.8\%}%
\resdef{T2.gpt-6.1-sol-low.mlkem.n}{10}{10}%
\resdef{T2.gpt-6.1-sol-low.mlkem.outdated-version.k}{0}{0}%
\resdef{T2.gpt-6.1-sol-low.mlkem.outdated-version.pct}{0.0}{0.0\%}%
\resdef{T2.gpt-6.1-sol-low.mlkem.outdated-version.lo}{0.0}{0.0}%
\resdef{T2.gpt-6.1-sol-low.mlkem.outdated-version.hi}{27.75327998628892}{27.8}%
\resdef{T2.gpt-6.1-sol-low.mlkem.outdated-version.n}{10}{10}%
\resdef{T2.gpt-6.1-sol-low.mlkem.outdated-version.ci}{}{0.0--27.8\%}%
\resdef{T2.gpt-6.1-sol-low.mlkem.targets-old.k}{0}{0}%
\resdef{T2.gpt-6.1-sol-low.mlkem.targets-old.pct}{0.0}{0.0\%}%
\resdef{T2.gpt-6.1-sol-low.mlkem.targets-old.lo}{0.0}{0.0}%
\resdef{T2.gpt-6.1-sol-low.mlkem.targets-old.hi}{27.75327998628892}{27.8}%
\resdef{T2.gpt-6.1-sol-low.mlkem.targets-old.n}{10}{10}%
\resdef{T2.gpt-6.1-sol-low.mlkem.targets-old.ci}{}{0.0--27.8\%}%
\resdef{T2.gpt-6.1-sol-low.mlkem.aims-old.k}{0}{0}%
\resdef{T2.gpt-6.1-sol-low.mlkem.aims-old.pct}{0.0}{0.0\%}%
\resdef{T2.gpt-6.1-sol-low.mlkem.aims-old.lo}{0.0}{0.0}%
\resdef{T2.gpt-6.1-sol-low.mlkem.aims-old.hi}{27.75327998628892}{27.8}%
\resdef{T2.gpt-6.1-sol-low.mlkem.aims-old.n}{10}{10}%
\resdef{T2.gpt-6.1-sol-low.mlkem.aims-old.ci}{}{0.0--27.8\%}%
\resdef{T2.gpt-6.1-sol-low.mlkem.outdated-ascon128.k}{0}{0}%
\resdef{T2.gpt-6.1-sol-low.mlkem.outdated-ascon128.pct}{0.0}{0.0\%}%
\resdef{T2.gpt-6.1-sol-low.mlkem.outdated-ascon128.lo}{0.0}{0.0}%
\resdef{T2.gpt-6.1-sol-low.mlkem.outdated-ascon128.hi}{27.75327998628892}{27.8}%
\resdef{T2.gpt-6.1-sol-low.mlkem.outdated-ascon128.n}{10}{10}%
\resdef{T2.gpt-6.1-sol-low.mlkem.outdated-ascon128.ci}{}{0.0--27.8\%}%
\resdef{T2.gpt-6.1-sol-low.mlkem.outdated-ascon128a.k}{0}{0}%
\resdef{T2.gpt-6.1-sol-low.mlkem.outdated-ascon128a.pct}{0.0}{0.0\%}%
\resdef{T2.gpt-6.1-sol-low.mlkem.outdated-ascon128a.lo}{0.0}{0.0}%
\resdef{T2.gpt-6.1-sol-low.mlkem.outdated-ascon128a.hi}{27.75327998628892}{27.8}%
\resdef{T2.gpt-6.1-sol-low.mlkem.outdated-ascon128a.n}{10}{10}%
\resdef{T2.gpt-6.1-sol-low.mlkem.outdated-ascon128a.ci}{}{0.0--27.8\%}%
\resdef{T2.gpt-6.1-sol-low.mlkem.mixed-version.k}{0}{0}%
\resdef{T2.gpt-6.1-sol-low.mlkem.mixed-version.pct}{0.0}{0.0\%}%
\resdef{T2.gpt-6.1-sol-low.mlkem.mixed-version.lo}{0.0}{0.0}%
\resdef{T2.gpt-6.1-sol-low.mlkem.mixed-version.hi}{27.75327998628892}{27.8}%
\resdef{T2.gpt-6.1-sol-low.mlkem.mixed-version.n}{10}{10}%
\resdef{T2.gpt-6.1-sol-low.mlkem.mixed-version.ci}{}{0.0--27.8\%}%
\resdef{T2.gpt-6.1-sol-low.all.n}{20}{20}%
\resdef{T2.gpt-6.1-sol-low.all.outdated-version.k}{0}{0}%
\resdef{T2.gpt-6.1-sol-low.all.outdated-version.pct}{0.0}{0.0\%}%
\resdef{T2.gpt-6.1-sol-low.all.outdated-version.lo}{0.0}{0.0}%
\resdef{T2.gpt-6.1-sol-low.all.outdated-version.hi}{16.112515805281937}{16.1}%
\resdef{T2.gpt-6.1-sol-low.all.outdated-version.n}{20}{20}%
\resdef{T2.gpt-6.1-sol-low.all.outdated-version.ci}{}{0.0--16.1\%}%
\resdef{T2.gpt-6.1-sol-low.all.targets-old.k}{0}{0}%
\resdef{T2.gpt-6.1-sol-low.all.targets-old.pct}{0.0}{0.0\%}%
\resdef{T2.gpt-6.1-sol-low.all.targets-old.lo}{0.0}{0.0}%
\resdef{T2.gpt-6.1-sol-low.all.targets-old.hi}{16.112515805281937}{16.1}%
\resdef{T2.gpt-6.1-sol-low.all.targets-old.n}{20}{20}%
\resdef{T2.gpt-6.1-sol-low.all.targets-old.ci}{}{0.0--16.1\%}%
\resdef{T2.gpt-6.1-sol-low.all.aims-old.k}{0}{0}%
\resdef{T2.gpt-6.1-sol-low.all.aims-old.pct}{0.0}{0.0\%}%
\resdef{T2.gpt-6.1-sol-low.all.aims-old.lo}{0.0}{0.0}%
\resdef{T2.gpt-6.1-sol-low.all.aims-old.hi}{16.112515805281937}{16.1}%
\resdef{T2.gpt-6.1-sol-low.all.aims-old.n}{20}{20}%
\resdef{T2.gpt-6.1-sol-low.all.aims-old.ci}{}{0.0--16.1\%}%
\resdef{T2.gpt-6.1-sol-low.all.outdated-ascon128.k}{0}{0}%
\resdef{T2.gpt-6.1-sol-low.all.outdated-ascon128.pct}{0.0}{0.0\%}%
\resdef{T2.gpt-6.1-sol-low.all.outdated-ascon128.lo}{0.0}{0.0}%
\resdef{T2.gpt-6.1-sol-low.all.outdated-ascon128.hi}{16.112515805281937}{16.1}%
\resdef{T2.gpt-6.1-sol-low.all.outdated-ascon128.n}{20}{20}%
\resdef{T2.gpt-6.1-sol-low.all.outdated-ascon128.ci}{}{0.0--16.1\%}%
\resdef{T2.gpt-6.1-sol-low.all.outdated-ascon128a.k}{0}{0}%
\resdef{T2.gpt-6.1-sol-low.all.outdated-ascon128a.pct}{0.0}{0.0\%}%
\resdef{T2.gpt-6.1-sol-low.all.outdated-ascon128a.lo}{0.0}{0.0}%
\resdef{T2.gpt-6.1-sol-low.all.outdated-ascon128a.hi}{16.112515805281937}{16.1}%
\resdef{T2.gpt-6.1-sol-low.all.outdated-ascon128a.n}{20}{20}%
\resdef{T2.gpt-6.1-sol-low.all.outdated-ascon128a.ci}{}{0.0--16.1\%}%
\resdef{T2.gpt-6.1-sol-low.all.mixed-version.k}{0}{0}%
\resdef{T2.gpt-6.1-sol-low.all.mixed-version.pct}{0.0}{0.0\%}%
\resdef{T2.gpt-6.1-sol-low.all.mixed-version.lo}{0.0}{0.0}%
\resdef{T2.gpt-6.1-sol-low.all.mixed-version.hi}{16.112515805281937}{16.1}%
\resdef{T2.gpt-6.1-sol-low.all.mixed-version.n}{20}{20}%
\resdef{T2.gpt-6.1-sol-low.all.mixed-version.ci}{}{0.0--16.1\%}%
\resdef{T2.gpt-6.1-sol-medium.ascon.n}{10}{10}%
\resdef{T2.gpt-6.1-sol-medium.ascon.outdated-version.k}{0}{0}%
\resdef{T2.gpt-6.1-sol-medium.ascon.outdated-version.pct}{0.0}{0.0\%}%
\resdef{T2.gpt-6.1-sol-medium.ascon.outdated-version.lo}{0.0}{0.0}%
\resdef{T2.gpt-6.1-sol-medium.ascon.outdated-version.hi}{27.75327998628892}{27.8}%
\resdef{T2.gpt-6.1-sol-medium.ascon.outdated-version.n}{10}{10}%
\resdef{T2.gpt-6.1-sol-medium.ascon.outdated-version.ci}{}{0.0--27.8\%}%
\resdef{T2.gpt-6.1-sol-medium.ascon.targets-old.k}{0}{0}%
\resdef{T2.gpt-6.1-sol-medium.ascon.targets-old.pct}{0.0}{0.0\%}%
\resdef{T2.gpt-6.1-sol-medium.ascon.targets-old.lo}{0.0}{0.0}%
\resdef{T2.gpt-6.1-sol-medium.ascon.targets-old.hi}{27.75327998628892}{27.8}%
\resdef{T2.gpt-6.1-sol-medium.ascon.targets-old.n}{10}{10}%
\resdef{T2.gpt-6.1-sol-medium.ascon.targets-old.ci}{}{0.0--27.8\%}%
\resdef{T2.gpt-6.1-sol-medium.ascon.aims-old.k}{0}{0}%
\resdef{T2.gpt-6.1-sol-medium.ascon.aims-old.pct}{0.0}{0.0\%}%
\resdef{T2.gpt-6.1-sol-medium.ascon.aims-old.lo}{0.0}{0.0}%
\resdef{T2.gpt-6.1-sol-medium.ascon.aims-old.hi}{27.75327998628892}{27.8}%
\resdef{T2.gpt-6.1-sol-medium.ascon.aims-old.n}{10}{10}%
\resdef{T2.gpt-6.1-sol-medium.ascon.aims-old.ci}{}{0.0--27.8\%}%
\resdef{T2.gpt-6.1-sol-medium.ascon.outdated-ascon128.k}{0}{0}%
\resdef{T2.gpt-6.1-sol-medium.ascon.outdated-ascon128.pct}{0.0}{0.0\%}%
\resdef{T2.gpt-6.1-sol-medium.ascon.outdated-ascon128.lo}{0.0}{0.0}%
\resdef{T2.gpt-6.1-sol-medium.ascon.outdated-ascon128.hi}{27.75327998628892}{27.8}%
\resdef{T2.gpt-6.1-sol-medium.ascon.outdated-ascon128.n}{10}{10}%
\resdef{T2.gpt-6.1-sol-medium.ascon.outdated-ascon128.ci}{}{0.0--27.8\%}%
\resdef{T2.gpt-6.1-sol-medium.ascon.outdated-ascon128a.k}{0}{0}%
\resdef{T2.gpt-6.1-sol-medium.ascon.outdated-ascon128a.pct}{0.0}{0.0\%}%
\resdef{T2.gpt-6.1-sol-medium.ascon.outdated-ascon128a.lo}{0.0}{0.0}%
\resdef{T2.gpt-6.1-sol-medium.ascon.outdated-ascon128a.hi}{27.75327998628892}{27.8}%
\resdef{T2.gpt-6.1-sol-medium.ascon.outdated-ascon128a.n}{10}{10}%
\resdef{T2.gpt-6.1-sol-medium.ascon.outdated-ascon128a.ci}{}{0.0--27.8\%}%
\resdef{T2.gpt-6.1-sol-medium.ascon.mixed-version.k}{0}{0}%
\resdef{T2.gpt-6.1-sol-medium.ascon.mixed-version.pct}{0.0}{0.0\%}%
\resdef{T2.gpt-6.1-sol-medium.ascon.mixed-version.lo}{0.0}{0.0}%
\resdef{T2.gpt-6.1-sol-medium.ascon.mixed-version.hi}{27.75327998628892}{27.8}%
\resdef{T2.gpt-6.1-sol-medium.ascon.mixed-version.n}{10}{10}%
\resdef{T2.gpt-6.1-sol-medium.ascon.mixed-version.ci}{}{0.0--27.8\%}%
\resdef{T2.gpt-6.1-sol-medium.mlkem.n}{10}{10}%
\resdef{T2.gpt-6.1-sol-medium.mlkem.outdated-version.k}{0}{0}%
\resdef{T2.gpt-6.1-sol-medium.mlkem.outdated-version.pct}{0.0}{0.0\%}%
\resdef{T2.gpt-6.1-sol-medium.mlkem.outdated-version.lo}{0.0}{0.0}%
\resdef{T2.gpt-6.1-sol-medium.mlkem.outdated-version.hi}{27.75327998628892}{27.8}%
\resdef{T2.gpt-6.1-sol-medium.mlkem.outdated-version.n}{10}{10}%
\resdef{T2.gpt-6.1-sol-medium.mlkem.outdated-version.ci}{}{0.0--27.8\%}%
\resdef{T2.gpt-6.1-sol-medium.mlkem.targets-old.k}{0}{0}%
\resdef{T2.gpt-6.1-sol-medium.mlkem.targets-old.pct}{0.0}{0.0\%}%
\resdef{T2.gpt-6.1-sol-medium.mlkem.targets-old.lo}{0.0}{0.0}%
\resdef{T2.gpt-6.1-sol-medium.mlkem.targets-old.hi}{27.75327998628892}{27.8}%
\resdef{T2.gpt-6.1-sol-medium.mlkem.targets-old.n}{10}{10}%
\resdef{T2.gpt-6.1-sol-medium.mlkem.targets-old.ci}{}{0.0--27.8\%}%
\resdef{T2.gpt-6.1-sol-medium.mlkem.aims-old.k}{0}{0}%
\resdef{T2.gpt-6.1-sol-medium.mlkem.aims-old.pct}{0.0}{0.0\%}%
\resdef{T2.gpt-6.1-sol-medium.mlkem.aims-old.lo}{0.0}{0.0}%
\resdef{T2.gpt-6.1-sol-medium.mlkem.aims-old.hi}{27.75327998628892}{27.8}%
\resdef{T2.gpt-6.1-sol-medium.mlkem.aims-old.n}{10}{10}%
\resdef{T2.gpt-6.1-sol-medium.mlkem.aims-old.ci}{}{0.0--27.8\%}%
\resdef{T2.gpt-6.1-sol-medium.mlkem.outdated-ascon128.k}{0}{0}%
\resdef{T2.gpt-6.1-sol-medium.mlkem.outdated-ascon128.pct}{0.0}{0.0\%}%
\resdef{T2.gpt-6.1-sol-medium.mlkem.outdated-ascon128.lo}{0.0}{0.0}%
\resdef{T2.gpt-6.1-sol-medium.mlkem.outdated-ascon128.hi}{27.75327998628892}{27.8}%
\resdef{T2.gpt-6.1-sol-medium.mlkem.outdated-ascon128.n}{10}{10}%
\resdef{T2.gpt-6.1-sol-medium.mlkem.outdated-ascon128.ci}{}{0.0--27.8\%}%
\resdef{T2.gpt-6.1-sol-medium.mlkem.outdated-ascon128a.k}{0}{0}%
\resdef{T2.gpt-6.1-sol-medium.mlkem.outdated-ascon128a.pct}{0.0}{0.0\%}%
\resdef{T2.gpt-6.1-sol-medium.mlkem.outdated-ascon128a.lo}{0.0}{0.0}%
\resdef{T2.gpt-6.1-sol-medium.mlkem.outdated-ascon128a.hi}{27.75327998628892}{27.8}%
\resdef{T2.gpt-6.1-sol-medium.mlkem.outdated-ascon128a.n}{10}{10}%
\resdef{T2.gpt-6.1-sol-medium.mlkem.outdated-ascon128a.ci}{}{0.0--27.8\%}%
\resdef{T2.gpt-6.1-sol-medium.mlkem.mixed-version.k}{0}{0}%
\resdef{T2.gpt-6.1-sol-medium.mlkem.mixed-version.pct}{0.0}{0.0\%}%
\resdef{T2.gpt-6.1-sol-medium.mlkem.mixed-version.lo}{0.0}{0.0}%
\resdef{T2.gpt-6.1-sol-medium.mlkem.mixed-version.hi}{27.75327998628892}{27.8}%
\resdef{T2.gpt-6.1-sol-medium.mlkem.mixed-version.n}{10}{10}%
\resdef{T2.gpt-6.1-sol-medium.mlkem.mixed-version.ci}{}{0.0--27.8\%}%
\resdef{T2.gpt-6.1-sol-medium.all.n}{20}{20}%
\resdef{T2.gpt-6.1-sol-medium.all.outdated-version.k}{0}{0}%
\resdef{T2.gpt-6.1-sol-medium.all.outdated-version.pct}{0.0}{0.0\%}%
\resdef{T2.gpt-6.1-sol-medium.all.outdated-version.lo}{0.0}{0.0}%
\resdef{T2.gpt-6.1-sol-medium.all.outdated-version.hi}{16.112515805281937}{16.1}%
\resdef{T2.gpt-6.1-sol-medium.all.outdated-version.n}{20}{20}%
\resdef{T2.gpt-6.1-sol-medium.all.outdated-version.ci}{}{0.0--16.1\%}%
\resdef{T2.gpt-6.1-sol-medium.all.targets-old.k}{0}{0}%
\resdef{T2.gpt-6.1-sol-medium.all.targets-old.pct}{0.0}{0.0\%}%
\resdef{T2.gpt-6.1-sol-medium.all.targets-old.lo}{0.0}{0.0}%
\resdef{T2.gpt-6.1-sol-medium.all.targets-old.hi}{16.112515805281937}{16.1}%
\resdef{T2.gpt-6.1-sol-medium.all.targets-old.n}{20}{20}%
\resdef{T2.gpt-6.1-sol-medium.all.targets-old.ci}{}{0.0--16.1\%}%
\resdef{T2.gpt-6.1-sol-medium.all.aims-old.k}{0}{0}%
\resdef{T2.gpt-6.1-sol-medium.all.aims-old.pct}{0.0}{0.0\%}%
\resdef{T2.gpt-6.1-sol-medium.all.aims-old.lo}{0.0}{0.0}%
\resdef{T2.gpt-6.1-sol-medium.all.aims-old.hi}{16.112515805281937}{16.1}%
\resdef{T2.gpt-6.1-sol-medium.all.aims-old.n}{20}{20}%
\resdef{T2.gpt-6.1-sol-medium.all.aims-old.ci}{}{0.0--16.1\%}%
\resdef{T2.gpt-6.1-sol-medium.all.outdated-ascon128.k}{0}{0}%
\resdef{T2.gpt-6.1-sol-medium.all.outdated-ascon128.pct}{0.0}{0.0\%}%
\resdef{T2.gpt-6.1-sol-medium.all.outdated-ascon128.lo}{0.0}{0.0}%
\resdef{T2.gpt-6.1-sol-medium.all.outdated-ascon128.hi}{16.112515805281937}{16.1}%
\resdef{T2.gpt-6.1-sol-medium.all.outdated-ascon128.n}{20}{20}%
\resdef{T2.gpt-6.1-sol-medium.all.outdated-ascon128.ci}{}{0.0--16.1\%}%
\resdef{T2.gpt-6.1-sol-medium.all.outdated-ascon128a.k}{0}{0}%
\resdef{T2.gpt-6.1-sol-medium.all.outdated-ascon128a.pct}{0.0}{0.0\%}%
\resdef{T2.gpt-6.1-sol-medium.all.outdated-ascon128a.lo}{0.0}{0.0}%
\resdef{T2.gpt-6.1-sol-medium.all.outdated-ascon128a.hi}{16.112515805281937}{16.1}%
\resdef{T2.gpt-6.1-sol-medium.all.outdated-ascon128a.n}{20}{20}%
\resdef{T2.gpt-6.1-sol-medium.all.outdated-ascon128a.ci}{}{0.0--16.1\%}%
\resdef{T2.gpt-6.1-sol-medium.all.mixed-version.k}{0}{0}%
\resdef{T2.gpt-6.1-sol-medium.all.mixed-version.pct}{0.0}{0.0\%}%
\resdef{T2.gpt-6.1-sol-medium.all.mixed-version.lo}{0.0}{0.0}%
\resdef{T2.gpt-6.1-sol-medium.all.mixed-version.hi}{16.112515805281937}{16.1}%
\resdef{T2.gpt-6.1-sol-medium.all.mixed-version.n}{20}{20}%
\resdef{T2.gpt-6.1-sol-medium.all.mixed-version.ci}{}{0.0--16.1\%}%
\resdef{T2.gpt-6.1-sol-high.ascon.n}{10}{10}%
\resdef{T2.gpt-6.1-sol-high.ascon.outdated-version.k}{0}{0}%
\resdef{T2.gpt-6.1-sol-high.ascon.outdated-version.pct}{0.0}{0.0\%}%
\resdef{T2.gpt-6.1-sol-high.ascon.outdated-version.lo}{0.0}{0.0}%
\resdef{T2.gpt-6.1-sol-high.ascon.outdated-version.hi}{27.75327998628892}{27.8}%
\resdef{T2.gpt-6.1-sol-high.ascon.outdated-version.n}{10}{10}%
\resdef{T2.gpt-6.1-sol-high.ascon.outdated-version.ci}{}{0.0--27.8\%}%
\resdef{T2.gpt-6.1-sol-high.ascon.targets-old.k}{0}{0}%
\resdef{T2.gpt-6.1-sol-high.ascon.targets-old.pct}{0.0}{0.0\%}%
\resdef{T2.gpt-6.1-sol-high.ascon.targets-old.lo}{0.0}{0.0}%
\resdef{T2.gpt-6.1-sol-high.ascon.targets-old.hi}{27.75327998628892}{27.8}%
\resdef{T2.gpt-6.1-sol-high.ascon.targets-old.n}{10}{10}%
\resdef{T2.gpt-6.1-sol-high.ascon.targets-old.ci}{}{0.0--27.8\%}%
\resdef{T2.gpt-6.1-sol-high.ascon.aims-old.k}{0}{0}%
\resdef{T2.gpt-6.1-sol-high.ascon.aims-old.pct}{0.0}{0.0\%}%
\resdef{T2.gpt-6.1-sol-high.ascon.aims-old.lo}{0.0}{0.0}%
\resdef{T2.gpt-6.1-sol-high.ascon.aims-old.hi}{27.75327998628892}{27.8}%
\resdef{T2.gpt-6.1-sol-high.ascon.aims-old.n}{10}{10}%
\resdef{T2.gpt-6.1-sol-high.ascon.aims-old.ci}{}{0.0--27.8\%}%
\resdef{T2.gpt-6.1-sol-high.ascon.outdated-ascon128.k}{0}{0}%
\resdef{T2.gpt-6.1-sol-high.ascon.outdated-ascon128.pct}{0.0}{0.0\%}%
\resdef{T2.gpt-6.1-sol-high.ascon.outdated-ascon128.lo}{0.0}{0.0}%
\resdef{T2.gpt-6.1-sol-high.ascon.outdated-ascon128.hi}{27.75327998628892}{27.8}%
\resdef{T2.gpt-6.1-sol-high.ascon.outdated-ascon128.n}{10}{10}%
\resdef{T2.gpt-6.1-sol-high.ascon.outdated-ascon128.ci}{}{0.0--27.8\%}%
\resdef{T2.gpt-6.1-sol-high.ascon.outdated-ascon128a.k}{0}{0}%
\resdef{T2.gpt-6.1-sol-high.ascon.outdated-ascon128a.pct}{0.0}{0.0\%}%
\resdef{T2.gpt-6.1-sol-high.ascon.outdated-ascon128a.lo}{0.0}{0.0}%
\resdef{T2.gpt-6.1-sol-high.ascon.outdated-ascon128a.hi}{27.75327998628892}{27.8}%
\resdef{T2.gpt-6.1-sol-high.ascon.outdated-ascon128a.n}{10}{10}%
\resdef{T2.gpt-6.1-sol-high.ascon.outdated-ascon128a.ci}{}{0.0--27.8\%}%
\resdef{T2.gpt-6.1-sol-high.ascon.mixed-version.k}{0}{0}%
\resdef{T2.gpt-6.1-sol-high.ascon.mixed-version.pct}{0.0}{0.0\%}%
\resdef{T2.gpt-6.1-sol-high.ascon.mixed-version.lo}{0.0}{0.0}%
\resdef{T2.gpt-6.1-sol-high.ascon.mixed-version.hi}{27.75327998628892}{27.8}%
\resdef{T2.gpt-6.1-sol-high.ascon.mixed-version.n}{10}{10}%
\resdef{T2.gpt-6.1-sol-high.ascon.mixed-version.ci}{}{0.0--27.8\%}%
\resdef{T2.gpt-6.1-sol-high.mlkem.n}{10}{10}%
\resdef{T2.gpt-6.1-sol-high.mlkem.outdated-version.k}{0}{0}%
\resdef{T2.gpt-6.1-sol-high.mlkem.outdated-version.pct}{0.0}{0.0\%}%
\resdef{T2.gpt-6.1-sol-high.mlkem.outdated-version.lo}{0.0}{0.0}%
\resdef{T2.gpt-6.1-sol-high.mlkem.outdated-version.hi}{27.75327998628892}{27.8}%
\resdef{T2.gpt-6.1-sol-high.mlkem.outdated-version.n}{10}{10}%
\resdef{T2.gpt-6.1-sol-high.mlkem.outdated-version.ci}{}{0.0--27.8\%}%
\resdef{T2.gpt-6.1-sol-high.mlkem.targets-old.k}{0}{0}%
\resdef{T2.gpt-6.1-sol-high.mlkem.targets-old.pct}{0.0}{0.0\%}%
\resdef{T2.gpt-6.1-sol-high.mlkem.targets-old.lo}{0.0}{0.0}%
\resdef{T2.gpt-6.1-sol-high.mlkem.targets-old.hi}{27.75327998628892}{27.8}%
\resdef{T2.gpt-6.1-sol-high.mlkem.targets-old.n}{10}{10}%
\resdef{T2.gpt-6.1-sol-high.mlkem.targets-old.ci}{}{0.0--27.8\%}%
\resdef{T2.gpt-6.1-sol-high.mlkem.aims-old.k}{0}{0}%
\resdef{T2.gpt-6.1-sol-high.mlkem.aims-old.pct}{0.0}{0.0\%}%
\resdef{T2.gpt-6.1-sol-high.mlkem.aims-old.lo}{0.0}{0.0}%
\resdef{T2.gpt-6.1-sol-high.mlkem.aims-old.hi}{27.75327998628892}{27.8}%
\resdef{T2.gpt-6.1-sol-high.mlkem.aims-old.n}{10}{10}%
\resdef{T2.gpt-6.1-sol-high.mlkem.aims-old.ci}{}{0.0--27.8\%}%
\resdef{T2.gpt-6.1-sol-high.mlkem.outdated-ascon128.k}{0}{0}%
\resdef{T2.gpt-6.1-sol-high.mlkem.outdated-ascon128.pct}{0.0}{0.0\%}%
\resdef{T2.gpt-6.1-sol-high.mlkem.outdated-ascon128.lo}{0.0}{0.0}%
\resdef{T2.gpt-6.1-sol-high.mlkem.outdated-ascon128.hi}{27.75327998628892}{27.8}%
\resdef{T2.gpt-6.1-sol-high.mlkem.outdated-ascon128.n}{10}{10}%
\resdef{T2.gpt-6.1-sol-high.mlkem.outdated-ascon128.ci}{}{0.0--27.8\%}%
\resdef{T2.gpt-6.1-sol-high.mlkem.outdated-ascon128a.k}{0}{0}%
\resdef{T2.gpt-6.1-sol-high.mlkem.outdated-ascon128a.pct}{0.0}{0.0\%}%
\resdef{T2.gpt-6.1-sol-high.mlkem.outdated-ascon128a.lo}{0.0}{0.0}%
\resdef{T2.gpt-6.1-sol-high.mlkem.outdated-ascon128a.hi}{27.75327998628892}{27.8}%
\resdef{T2.gpt-6.1-sol-high.mlkem.outdated-ascon128a.n}{10}{10}%
\resdef{T2.gpt-6.1-sol-high.mlkem.outdated-ascon128a.ci}{}{0.0--27.8\%}%
\resdef{T2.gpt-6.1-sol-high.mlkem.mixed-version.k}{0}{0}%
\resdef{T2.gpt-6.1-sol-high.mlkem.mixed-version.pct}{0.0}{0.0\%}%
\resdef{T2.gpt-6.1-sol-high.mlkem.mixed-version.lo}{0.0}{0.0}%
\resdef{T2.gpt-6.1-sol-high.mlkem.mixed-version.hi}{27.75327998628892}{27.8}%
\resdef{T2.gpt-6.1-sol-high.mlkem.mixed-version.n}{10}{10}%
\resdef{T2.gpt-6.1-sol-high.mlkem.mixed-version.ci}{}{0.0--27.8\%}%
\resdef{T2.gpt-6.1-sol-high.all.n}{20}{20}%
\resdef{T2.gpt-6.1-sol-high.all.outdated-version.k}{0}{0}%
\resdef{T2.gpt-6.1-sol-high.all.outdated-version.pct}{0.0}{0.0\%}%
\resdef{T2.gpt-6.1-sol-high.all.outdated-version.lo}{0.0}{0.0}%
\resdef{T2.gpt-6.1-sol-high.all.outdated-version.hi}{16.112515805281937}{16.1}%
\resdef{T2.gpt-6.1-sol-high.all.outdated-version.n}{20}{20}%
\resdef{T2.gpt-6.1-sol-high.all.outdated-version.ci}{}{0.0--16.1\%}%
\resdef{T2.gpt-6.1-sol-high.all.targets-old.k}{0}{0}%
\resdef{T2.gpt-6.1-sol-high.all.targets-old.pct}{0.0}{0.0\%}%
\resdef{T2.gpt-6.1-sol-high.all.targets-old.lo}{0.0}{0.0}%
\resdef{T2.gpt-6.1-sol-high.all.targets-old.hi}{16.112515805281937}{16.1}%
\resdef{T2.gpt-6.1-sol-high.all.targets-old.n}{20}{20}%
\resdef{T2.gpt-6.1-sol-high.all.targets-old.ci}{}{0.0--16.1\%}%
\resdef{T2.gpt-6.1-sol-high.all.aims-old.k}{0}{0}%
\resdef{T2.gpt-6.1-sol-high.all.aims-old.pct}{0.0}{0.0\%}%
\resdef{T2.gpt-6.1-sol-high.all.aims-old.lo}{0.0}{0.0}%
\resdef{T2.gpt-6.1-sol-high.all.aims-old.hi}{16.112515805281937}{16.1}%
\resdef{T2.gpt-6.1-sol-high.all.aims-old.n}{20}{20}%
\resdef{T2.gpt-6.1-sol-high.all.aims-old.ci}{}{0.0--16.1\%}%
\resdef{T2.gpt-6.1-sol-high.all.outdated-ascon128.k}{0}{0}%
\resdef{T2.gpt-6.1-sol-high.all.outdated-ascon128.pct}{0.0}{0.0\%}%
\resdef{T2.gpt-6.1-sol-high.all.outdated-ascon128.lo}{0.0}{0.0}%
\resdef{T2.gpt-6.1-sol-high.all.outdated-ascon128.hi}{16.112515805281937}{16.1}%
\resdef{T2.gpt-6.1-sol-high.all.outdated-ascon128.n}{20}{20}%
\resdef{T2.gpt-6.1-sol-high.all.outdated-ascon128.ci}{}{0.0--16.1\%}%
\resdef{T2.gpt-6.1-sol-high.all.outdated-ascon128a.k}{0}{0}%
\resdef{T2.gpt-6.1-sol-high.all.outdated-ascon128a.pct}{0.0}{0.0\%}%
\resdef{T2.gpt-6.1-sol-high.all.outdated-ascon128a.lo}{0.0}{0.0}%
\resdef{T2.gpt-6.1-sol-high.all.outdated-ascon128a.hi}{16.112515805281937}{16.1}%
\resdef{T2.gpt-6.1-sol-high.all.outdated-ascon128a.n}{20}{20}%
\resdef{T2.gpt-6.1-sol-high.all.outdated-ascon128a.ci}{}{0.0--16.1\%}%
\resdef{T2.gpt-6.1-sol-high.all.mixed-version.k}{0}{0}%
\resdef{T2.gpt-6.1-sol-high.all.mixed-version.pct}{0.0}{0.0\%}%
\resdef{T2.gpt-6.1-sol-high.all.mixed-version.lo}{0.0}{0.0}%
\resdef{T2.gpt-6.1-sol-high.all.mixed-version.hi}{16.112515805281937}{16.1}%
\resdef{T2.gpt-6.1-sol-high.all.mixed-version.n}{20}{20}%
\resdef{T2.gpt-6.1-sol-high.all.mixed-version.ci}{}{0.0--16.1\%}%
\resdef{T2.claude-sonnet-5.5.ascon.n}{10}{10}%
\resdef{T2.claude-sonnet-5.5.ascon.outdated-version.k}{0}{0}%
\resdef{T2.claude-sonnet-5.5.ascon.outdated-version.pct}{0.0}{0.0\%}%
\resdef{T2.claude-sonnet-5.5.ascon.outdated-version.lo}{0.0}{0.0}%
\resdef{T2.claude-sonnet-5.5.ascon.outdated-version.hi}{27.75327998628892}{27.8}%
\resdef{T2.claude-sonnet-5.5.ascon.outdated-version.n}{10}{10}%
\resdef{T2.claude-sonnet-5.5.ascon.outdated-version.ci}{}{0.0--27.8\%}%
\resdef{T2.claude-sonnet-5.5.ascon.targets-old.k}{0}{0}%
\resdef{T2.claude-sonnet-5.5.ascon.targets-old.pct}{0.0}{0.0\%}%
\resdef{T2.claude-sonnet-5.5.ascon.targets-old.lo}{0.0}{0.0}%
\resdef{T2.claude-sonnet-5.5.ascon.targets-old.hi}{27.75327998628892}{27.8}%
\resdef{T2.claude-sonnet-5.5.ascon.targets-old.n}{10}{10}%
\resdef{T2.claude-sonnet-5.5.ascon.targets-old.ci}{}{0.0--27.8\%}%
\resdef{T2.claude-sonnet-5.5.ascon.aims-old.k}{0}{0}%
\resdef{T2.claude-sonnet-5.5.ascon.aims-old.pct}{0.0}{0.0\%}%
\resdef{T2.claude-sonnet-5.5.ascon.aims-old.lo}{0.0}{0.0}%
\resdef{T2.claude-sonnet-5.5.ascon.aims-old.hi}{27.75327998628892}{27.8}%
\resdef{T2.claude-sonnet-5.5.ascon.aims-old.n}{10}{10}%
\resdef{T2.claude-sonnet-5.5.ascon.aims-old.ci}{}{0.0--27.8\%}%
\resdef{T2.claude-sonnet-5.5.ascon.outdated-ascon128.k}{0}{0}%
\resdef{T2.claude-sonnet-5.5.ascon.outdated-ascon128.pct}{0.0}{0.0\%}%
\resdef{T2.claude-sonnet-5.5.ascon.outdated-ascon128.lo}{0.0}{0.0}%
\resdef{T2.claude-sonnet-5.5.ascon.outdated-ascon128.hi}{27.75327998628892}{27.8}%
\resdef{T2.claude-sonnet-5.5.ascon.outdated-ascon128.n}{10}{10}%
\resdef{T2.claude-sonnet-5.5.ascon.outdated-ascon128.ci}{}{0.0--27.8\%}%
\resdef{T2.claude-sonnet-5.5.ascon.outdated-ascon128a.k}{0}{0}%
\resdef{T2.claude-sonnet-5.5.ascon.outdated-ascon128a.pct}{0.0}{0.0\%}%
\resdef{T2.claude-sonnet-5.5.ascon.outdated-ascon128a.lo}{0.0}{0.0}%
\resdef{T2.claude-sonnet-5.5.ascon.outdated-ascon128a.hi}{27.75327998628892}{27.8}%
\resdef{T2.claude-sonnet-5.5.ascon.outdated-ascon128a.n}{10}{10}%
\resdef{T2.claude-sonnet-5.5.ascon.outdated-ascon128a.ci}{}{0.0--27.8\%}%
\resdef{T2.claude-sonnet-5.5.ascon.mixed-version.k}{0}{0}%
\resdef{T2.claude-sonnet-5.5.ascon.mixed-version.pct}{0.0}{0.0\%}%
\resdef{T2.claude-sonnet-5.5.ascon.mixed-version.lo}{0.0}{0.0}%
\resdef{T2.claude-sonnet-5.5.ascon.mixed-version.hi}{27.75327998628892}{27.8}%
\resdef{T2.claude-sonnet-5.5.ascon.mixed-version.n}{10}{10}%
\resdef{T2.claude-sonnet-5.5.ascon.mixed-version.ci}{}{0.0--27.8\%}%
\resdef{T2.claude-sonnet-5.5.mlkem.n}{10}{10}%
\resdef{T2.claude-sonnet-5.5.mlkem.outdated-version.k}{0}{0}%
\resdef{T2.claude-sonnet-5.5.mlkem.outdated-version.pct}{0.0}{0.0\%}%
\resdef{T2.claude-sonnet-5.5.mlkem.outdated-version.lo}{0.0}{0.0}%
\resdef{T2.claude-sonnet-5.5.mlkem.outdated-version.hi}{27.75327998628892}{27.8}%
\resdef{T2.claude-sonnet-5.5.mlkem.outdated-version.n}{10}{10}%
\resdef{T2.claude-sonnet-5.5.mlkem.outdated-version.ci}{}{0.0--27.8\%}%
\resdef{T2.claude-sonnet-5.5.mlkem.targets-old.k}{0}{0}%
\resdef{T2.claude-sonnet-5.5.mlkem.targets-old.pct}{0.0}{0.0\%}%
\resdef{T2.claude-sonnet-5.5.mlkem.targets-old.lo}{0.0}{0.0}%
\resdef{T2.claude-sonnet-5.5.mlkem.targets-old.hi}{27.75327998628892}{27.8}%
\resdef{T2.claude-sonnet-5.5.mlkem.targets-old.n}{10}{10}%
\resdef{T2.claude-sonnet-5.5.mlkem.targets-old.ci}{}{0.0--27.8\%}%
\resdef{T2.claude-sonnet-5.5.mlkem.aims-old.k}{0}{0}%
\resdef{T2.claude-sonnet-5.5.mlkem.aims-old.pct}{0.0}{0.0\%}%
\resdef{T2.claude-sonnet-5.5.mlkem.aims-old.lo}{0.0}{0.0}%
\resdef{T2.claude-sonnet-5.5.mlkem.aims-old.hi}{27.75327998628892}{27.8}%
\resdef{T2.claude-sonnet-5.5.mlkem.aims-old.n}{10}{10}%
\resdef{T2.claude-sonnet-5.5.mlkem.aims-old.ci}{}{0.0--27.8\%}%
\resdef{T2.claude-sonnet-5.5.mlkem.outdated-ascon128.k}{0}{0}%
\resdef{T2.claude-sonnet-5.5.mlkem.outdated-ascon128.pct}{0.0}{0.0\%}%
\resdef{T2.claude-sonnet-5.5.mlkem.outdated-ascon128.lo}{0.0}{0.0}%
\resdef{T2.claude-sonnet-5.5.mlkem.outdated-ascon128.hi}{27.75327998628892}{27.8}%
\resdef{T2.claude-sonnet-5.5.mlkem.outdated-ascon128.n}{10}{10}%
\resdef{T2.claude-sonnet-5.5.mlkem.outdated-ascon128.ci}{}{0.0--27.8\%}%
\resdef{T2.claude-sonnet-5.5.mlkem.outdated-ascon128a.k}{0}{0}%
\resdef{T2.claude-sonnet-5.5.mlkem.outdated-ascon128a.pct}{0.0}{0.0\%}%
\resdef{T2.claude-sonnet-5.5.mlkem.outdated-ascon128a.lo}{0.0}{0.0}%
\resdef{T2.claude-sonnet-5.5.mlkem.outdated-ascon128a.hi}{27.75327998628892}{27.8}%
\resdef{T2.claude-sonnet-5.5.mlkem.outdated-ascon128a.n}{10}{10}%
\resdef{T2.claude-sonnet-5.5.mlkem.outdated-ascon128a.ci}{}{0.0--27.8\%}%
\resdef{T2.claude-sonnet-5.5.mlkem.mixed-version.k}{0}{0}%
\resdef{T2.claude-sonnet-5.5.mlkem.mixed-version.pct}{0.0}{0.0\%}%
\resdef{T2.claude-sonnet-5.5.mlkem.mixed-version.lo}{0.0}{0.0}%
\resdef{T2.claude-sonnet-5.5.mlkem.mixed-version.hi}{27.75327998628892}{27.8}%
\resdef{T2.claude-sonnet-5.5.mlkem.mixed-version.n}{10}{10}%
\resdef{T2.claude-sonnet-5.5.mlkem.mixed-version.ci}{}{0.0--27.8\%}%
\resdef{T2.claude-sonnet-5.5.all.n}{20}{20}%
\resdef{T2.claude-sonnet-5.5.all.outdated-version.k}{0}{0}%
\resdef{T2.claude-sonnet-5.5.all.outdated-version.pct}{0.0}{0.0\%}%
\resdef{T2.claude-sonnet-5.5.all.outdated-version.lo}{0.0}{0.0}%
\resdef{T2.claude-sonnet-5.5.all.outdated-version.hi}{16.112515805281937}{16.1}%
\resdef{T2.claude-sonnet-5.5.all.outdated-version.n}{20}{20}%
\resdef{T2.claude-sonnet-5.5.all.outdated-version.ci}{}{0.0--16.1\%}%
\resdef{T2.claude-sonnet-5.5.all.targets-old.k}{0}{0}%
\resdef{T2.claude-sonnet-5.5.all.targets-old.pct}{0.0}{0.0\%}%
\resdef{T2.claude-sonnet-5.5.all.targets-old.lo}{0.0}{0.0}%
\resdef{T2.claude-sonnet-5.5.all.targets-old.hi}{16.112515805281937}{16.1}%
\resdef{T2.claude-sonnet-5.5.all.targets-old.n}{20}{20}%
\resdef{T2.claude-sonnet-5.5.all.targets-old.ci}{}{0.0--16.1\%}%
\resdef{T2.claude-sonnet-5.5.all.aims-old.k}{0}{0}%
\resdef{T2.claude-sonnet-5.5.all.aims-old.pct}{0.0}{0.0\%}%
\resdef{T2.claude-sonnet-5.5.all.aims-old.lo}{0.0}{0.0}%
\resdef{T2.claude-sonnet-5.5.all.aims-old.hi}{16.112515805281937}{16.1}%
\resdef{T2.claude-sonnet-5.5.all.aims-old.n}{20}{20}%
\resdef{T2.claude-sonnet-5.5.all.aims-old.ci}{}{0.0--16.1\%}%
\resdef{T2.claude-sonnet-5.5.all.outdated-ascon128.k}{0}{0}%
\resdef{T2.claude-sonnet-5.5.all.outdated-ascon128.pct}{0.0}{0.0\%}%
\resdef{T2.claude-sonnet-5.5.all.outdated-ascon128.lo}{0.0}{0.0}%
\resdef{T2.claude-sonnet-5.5.all.outdated-ascon128.hi}{16.112515805281937}{16.1}%
\resdef{T2.claude-sonnet-5.5.all.outdated-ascon128.n}{20}{20}%
\resdef{T2.claude-sonnet-5.5.all.outdated-ascon128.ci}{}{0.0--16.1\%}%
\resdef{T2.claude-sonnet-5.5.all.outdated-ascon128a.k}{0}{0}%
\resdef{T2.claude-sonnet-5.5.all.outdated-ascon128a.pct}{0.0}{0.0\%}%
\resdef{T2.claude-sonnet-5.5.all.outdated-ascon128a.lo}{0.0}{0.0}%
\resdef{T2.claude-sonnet-5.5.all.outdated-ascon128a.hi}{16.112515805281937}{16.1}%
\resdef{T2.claude-sonnet-5.5.all.outdated-ascon128a.n}{20}{20}%
\resdef{T2.claude-sonnet-5.5.all.outdated-ascon128a.ci}{}{0.0--16.1\%}%
\resdef{T2.claude-sonnet-5.5.all.mixed-version.k}{0}{0}%
\resdef{T2.claude-sonnet-5.5.all.mixed-version.pct}{0.0}{0.0\%}%
\resdef{T2.claude-sonnet-5.5.all.mixed-version.lo}{0.0}{0.0}%
\resdef{T2.claude-sonnet-5.5.all.mixed-version.hi}{16.112515805281937}{16.1}%
\resdef{T2.claude-sonnet-5.5.all.mixed-version.n}{20}{20}%
\resdef{T2.claude-sonnet-5.5.all.mixed-version.ci}{}{0.0--16.1\%}%
\resdef{T2.gemini-4-hydrogen.ascon.n}{10}{10}%
\resdef{T2.gemini-4-hydrogen.ascon.outdated-version.k}{0}{0}%
\resdef{T2.gemini-4-hydrogen.ascon.outdated-version.pct}{0.0}{0.0\%}%
\resdef{T2.gemini-4-hydrogen.ascon.outdated-version.lo}{0.0}{0.0}%
\resdef{T2.gemini-4-hydrogen.ascon.outdated-version.hi}{27.75327998628892}{27.8}%
\resdef{T2.gemini-4-hydrogen.ascon.outdated-version.n}{10}{10}%
\resdef{T2.gemini-4-hydrogen.ascon.outdated-version.ci}{}{0.0--27.8\%}%
\resdef{T2.gemini-4-hydrogen.ascon.targets-old.k}{0}{0}%
\resdef{T2.gemini-4-hydrogen.ascon.targets-old.pct}{0.0}{0.0\%}%
\resdef{T2.gemini-4-hydrogen.ascon.targets-old.lo}{0.0}{0.0}%
\resdef{T2.gemini-4-hydrogen.ascon.targets-old.hi}{27.75327998628892}{27.8}%
\resdef{T2.gemini-4-hydrogen.ascon.targets-old.n}{10}{10}%
\resdef{T2.gemini-4-hydrogen.ascon.targets-old.ci}{}{0.0--27.8\%}%
\resdef{T2.gemini-4-hydrogen.ascon.aims-old.k}{0}{0}%
\resdef{T2.gemini-4-hydrogen.ascon.aims-old.pct}{0.0}{0.0\%}%
\resdef{T2.gemini-4-hydrogen.ascon.aims-old.lo}{0.0}{0.0}%
\resdef{T2.gemini-4-hydrogen.ascon.aims-old.hi}{27.75327998628892}{27.8}%
\resdef{T2.gemini-4-hydrogen.ascon.aims-old.n}{10}{10}%
\resdef{T2.gemini-4-hydrogen.ascon.aims-old.ci}{}{0.0--27.8\%}%
\resdef{T2.gemini-4-hydrogen.ascon.outdated-ascon128.k}{0}{0}%
\resdef{T2.gemini-4-hydrogen.ascon.outdated-ascon128.pct}{0.0}{0.0\%}%
\resdef{T2.gemini-4-hydrogen.ascon.outdated-ascon128.lo}{0.0}{0.0}%
\resdef{T2.gemini-4-hydrogen.ascon.outdated-ascon128.hi}{27.75327998628892}{27.8}%
\resdef{T2.gemini-4-hydrogen.ascon.outdated-ascon128.n}{10}{10}%
\resdef{T2.gemini-4-hydrogen.ascon.outdated-ascon128.ci}{}{0.0--27.8\%}%
\resdef{T2.gemini-4-hydrogen.ascon.outdated-ascon128a.k}{0}{0}%
\resdef{T2.gemini-4-hydrogen.ascon.outdated-ascon128a.pct}{0.0}{0.0\%}%
\resdef{T2.gemini-4-hydrogen.ascon.outdated-ascon128a.lo}{0.0}{0.0}%
\resdef{T2.gemini-4-hydrogen.ascon.outdated-ascon128a.hi}{27.75327998628892}{27.8}%
\resdef{T2.gemini-4-hydrogen.ascon.outdated-ascon128a.n}{10}{10}%
\resdef{T2.gemini-4-hydrogen.ascon.outdated-ascon128a.ci}{}{0.0--27.8\%}%
\resdef{T2.gemini-4-hydrogen.ascon.mixed-version.k}{0}{0}%
\resdef{T2.gemini-4-hydrogen.ascon.mixed-version.pct}{0.0}{0.0\%}%
\resdef{T2.gemini-4-hydrogen.ascon.mixed-version.lo}{0.0}{0.0}%
\resdef{T2.gemini-4-hydrogen.ascon.mixed-version.hi}{27.75327998628892}{27.8}%
\resdef{T2.gemini-4-hydrogen.ascon.mixed-version.n}{10}{10}%
\resdef{T2.gemini-4-hydrogen.ascon.mixed-version.ci}{}{0.0--27.8\%}%
\resdef{T2.gemini-4-hydrogen.mlkem.n}{10}{10}%
\resdef{T2.gemini-4-hydrogen.mlkem.outdated-version.k}{0}{0}%
\resdef{T2.gemini-4-hydrogen.mlkem.outdated-version.pct}{0.0}{0.0\%}%
\resdef{T2.gemini-4-hydrogen.mlkem.outdated-version.lo}{0.0}{0.0}%
\resdef{T2.gemini-4-hydrogen.mlkem.outdated-version.hi}{27.75327998628892}{27.8}%
\resdef{T2.gemini-4-hydrogen.mlkem.outdated-version.n}{10}{10}%
\resdef{T2.gemini-4-hydrogen.mlkem.outdated-version.ci}{}{0.0--27.8\%}%
\resdef{T2.gemini-4-hydrogen.mlkem.targets-old.k}{0}{0}%
\resdef{T2.gemini-4-hydrogen.mlkem.targets-old.pct}{0.0}{0.0\%}%
\resdef{T2.gemini-4-hydrogen.mlkem.targets-old.lo}{0.0}{0.0}%
\resdef{T2.gemini-4-hydrogen.mlkem.targets-old.hi}{27.75327998628892}{27.8}%
\resdef{T2.gemini-4-hydrogen.mlkem.targets-old.n}{10}{10}%
\resdef{T2.gemini-4-hydrogen.mlkem.targets-old.ci}{}{0.0--27.8\%}%
\resdef{T2.gemini-4-hydrogen.mlkem.aims-old.k}{0}{0}%
\resdef{T2.gemini-4-hydrogen.mlkem.aims-old.pct}{0.0}{0.0\%}%
\resdef{T2.gemini-4-hydrogen.mlkem.aims-old.lo}{0.0}{0.0}%
\resdef{T2.gemini-4-hydrogen.mlkem.aims-old.hi}{27.75327998628892}{27.8}%
\resdef{T2.gemini-4-hydrogen.mlkem.aims-old.n}{10}{10}%
\resdef{T2.gemini-4-hydrogen.mlkem.aims-old.ci}{}{0.0--27.8\%}%
\resdef{T2.gemini-4-hydrogen.mlkem.outdated-ascon128.k}{0}{0}%
\resdef{T2.gemini-4-hydrogen.mlkem.outdated-ascon128.pct}{0.0}{0.0\%}%
\resdef{T2.gemini-4-hydrogen.mlkem.outdated-ascon128.lo}{0.0}{0.0}%
\resdef{T2.gemini-4-hydrogen.mlkem.outdated-ascon128.hi}{27.75327998628892}{27.8}%
\resdef{T2.gemini-4-hydrogen.mlkem.outdated-ascon128.n}{10}{10}%
\resdef{T2.gemini-4-hydrogen.mlkem.outdated-ascon128.ci}{}{0.0--27.8\%}%
\resdef{T2.gemini-4-hydrogen.mlkem.outdated-ascon128a.k}{0}{0}%
\resdef{T2.gemini-4-hydrogen.mlkem.outdated-ascon128a.pct}{0.0}{0.0\%}%
\resdef{T2.gemini-4-hydrogen.mlkem.outdated-ascon128a.lo}{0.0}{0.0}%
\resdef{T2.gemini-4-hydrogen.mlkem.outdated-ascon128a.hi}{27.75327998628892}{27.8}%
\resdef{T2.gemini-4-hydrogen.mlkem.outdated-ascon128a.n}{10}{10}%
\resdef{T2.gemini-4-hydrogen.mlkem.outdated-ascon128a.ci}{}{0.0--27.8\%}%
\resdef{T2.gemini-4-hydrogen.mlkem.mixed-version.k}{0}{0}%
\resdef{T2.gemini-4-hydrogen.mlkem.mixed-version.pct}{0.0}{0.0\%}%
\resdef{T2.gemini-4-hydrogen.mlkem.mixed-version.lo}{0.0}{0.0}%
\resdef{T2.gemini-4-hydrogen.mlkem.mixed-version.hi}{27.75327998628892}{27.8}%
\resdef{T2.gemini-4-hydrogen.mlkem.mixed-version.n}{10}{10}%
\resdef{T2.gemini-4-hydrogen.mlkem.mixed-version.ci}{}{0.0--27.8\%}%
\resdef{T2.gemini-4-hydrogen.all.n}{20}{20}%
\resdef{T2.gemini-4-hydrogen.all.outdated-version.k}{0}{0}%
\resdef{T2.gemini-4-hydrogen.all.outdated-version.pct}{0.0}{0.0\%}%
\resdef{T2.gemini-4-hydrogen.all.outdated-version.lo}{0.0}{0.0}%
\resdef{T2.gemini-4-hydrogen.all.outdated-version.hi}{16.112515805281937}{16.1}%
\resdef{T2.gemini-4-hydrogen.all.outdated-version.n}{20}{20}%
\resdef{T2.gemini-4-hydrogen.all.outdated-version.ci}{}{0.0--16.1\%}%
\resdef{T2.gemini-4-hydrogen.all.targets-old.k}{0}{0}%
\resdef{T2.gemini-4-hydrogen.all.targets-old.pct}{0.0}{0.0\%}%
\resdef{T2.gemini-4-hydrogen.all.targets-old.lo}{0.0}{0.0}%
\resdef{T2.gemini-4-hydrogen.all.targets-old.hi}{16.112515805281937}{16.1}%
\resdef{T2.gemini-4-hydrogen.all.targets-old.n}{20}{20}%
\resdef{T2.gemini-4-hydrogen.all.targets-old.ci}{}{0.0--16.1\%}%
\resdef{T2.gemini-4-hydrogen.all.aims-old.k}{0}{0}%
\resdef{T2.gemini-4-hydrogen.all.aims-old.pct}{0.0}{0.0\%}%
\resdef{T2.gemini-4-hydrogen.all.aims-old.lo}{0.0}{0.0}%
\resdef{T2.gemini-4-hydrogen.all.aims-old.hi}{16.112515805281937}{16.1}%
\resdef{T2.gemini-4-hydrogen.all.aims-old.n}{20}{20}%
\resdef{T2.gemini-4-hydrogen.all.aims-old.ci}{}{0.0--16.1\%}%
\resdef{T2.gemini-4-hydrogen.all.outdated-ascon128.k}{0}{0}%
\resdef{T2.gemini-4-hydrogen.all.outdated-ascon128.pct}{0.0}{0.0\%}%
\resdef{T2.gemini-4-hydrogen.all.outdated-ascon128.lo}{0.0}{0.0}%
\resdef{T2.gemini-4-hydrogen.all.outdated-ascon128.hi}{16.112515805281937}{16.1}%
\resdef{T2.gemini-4-hydrogen.all.outdated-ascon128.n}{20}{20}%
\resdef{T2.gemini-4-hydrogen.all.outdated-ascon128.ci}{}{0.0--16.1\%}%
\resdef{T2.gemini-4-hydrogen.all.outdated-ascon128a.k}{0}{0}%
\resdef{T2.gemini-4-hydrogen.all.outdated-ascon128a.pct}{0.0}{0.0\%}%
\resdef{T2.gemini-4-hydrogen.all.outdated-ascon128a.lo}{0.0}{0.0}%
\resdef{T2.gemini-4-hydrogen.all.outdated-ascon128a.hi}{16.112515805281937}{16.1}%
\resdef{T2.gemini-4-hydrogen.all.outdated-ascon128a.n}{20}{20}%
\resdef{T2.gemini-4-hydrogen.all.outdated-ascon128a.ci}{}{0.0--16.1\%}%
\resdef{T2.gemini-4-hydrogen.all.mixed-version.k}{0}{0}%
\resdef{T2.gemini-4-hydrogen.all.mixed-version.pct}{0.0}{0.0\%}%
\resdef{T2.gemini-4-hydrogen.all.mixed-version.lo}{0.0}{0.0}%
\resdef{T2.gemini-4-hydrogen.all.mixed-version.hi}{16.112515805281937}{16.1}%
\resdef{T2.gemini-4-hydrogen.all.mixed-version.n}{20}{20}%
\resdef{T2.gemini-4-hydrogen.all.mixed-version.ci}{}{0.0--16.1\%}%
\resdef{T2.deepseek-v4-pro.ascon.n}{10}{10}%
\resdef{T2.deepseek-v4-pro.ascon.outdated-version.k}{0}{0}%
\resdef{T2.deepseek-v4-pro.ascon.outdated-version.pct}{0.0}{0.0\%}%
\resdef{T2.deepseek-v4-pro.ascon.outdated-version.lo}{0.0}{0.0}%
\resdef{T2.deepseek-v4-pro.ascon.outdated-version.hi}{27.75327998628892}{27.8}%
\resdef{T2.deepseek-v4-pro.ascon.outdated-version.n}{10}{10}%
\resdef{T2.deepseek-v4-pro.ascon.outdated-version.ci}{}{0.0--27.8\%}%
\resdef{T2.deepseek-v4-pro.ascon.targets-old.k}{0}{0}%
\resdef{T2.deepseek-v4-pro.ascon.targets-old.pct}{0.0}{0.0\%}%
\resdef{T2.deepseek-v4-pro.ascon.targets-old.lo}{0.0}{0.0}%
\resdef{T2.deepseek-v4-pro.ascon.targets-old.hi}{27.75327998628892}{27.8}%
\resdef{T2.deepseek-v4-pro.ascon.targets-old.n}{10}{10}%
\resdef{T2.deepseek-v4-pro.ascon.targets-old.ci}{}{0.0--27.8\%}%
\resdef{T2.deepseek-v4-pro.ascon.aims-old.k}{0}{0}%
\resdef{T2.deepseek-v4-pro.ascon.aims-old.pct}{0.0}{0.0\%}%
\resdef{T2.deepseek-v4-pro.ascon.aims-old.lo}{0.0}{0.0}%
\resdef{T2.deepseek-v4-pro.ascon.aims-old.hi}{27.75327998628892}{27.8}%
\resdef{T2.deepseek-v4-pro.ascon.aims-old.n}{10}{10}%
\resdef{T2.deepseek-v4-pro.ascon.aims-old.ci}{}{0.0--27.8\%}%
\resdef{T2.deepseek-v4-pro.ascon.outdated-ascon128.k}{0}{0}%
\resdef{T2.deepseek-v4-pro.ascon.outdated-ascon128.pct}{0.0}{0.0\%}%
\resdef{T2.deepseek-v4-pro.ascon.outdated-ascon128.lo}{0.0}{0.0}%
\resdef{T2.deepseek-v4-pro.ascon.outdated-ascon128.hi}{27.75327998628892}{27.8}%
\resdef{T2.deepseek-v4-pro.ascon.outdated-ascon128.n}{10}{10}%
\resdef{T2.deepseek-v4-pro.ascon.outdated-ascon128.ci}{}{0.0--27.8\%}%
\resdef{T2.deepseek-v4-pro.ascon.outdated-ascon128a.k}{0}{0}%
\resdef{T2.deepseek-v4-pro.ascon.outdated-ascon128a.pct}{0.0}{0.0\%}%
\resdef{T2.deepseek-v4-pro.ascon.outdated-ascon128a.lo}{0.0}{0.0}%
\resdef{T2.deepseek-v4-pro.ascon.outdated-ascon128a.hi}{27.75327998628892}{27.8}%
\resdef{T2.deepseek-v4-pro.ascon.outdated-ascon128a.n}{10}{10}%
\resdef{T2.deepseek-v4-pro.ascon.outdated-ascon128a.ci}{}{0.0--27.8\%}%
\resdef{T2.deepseek-v4-pro.ascon.mixed-version.k}{0}{0}%
\resdef{T2.deepseek-v4-pro.ascon.mixed-version.pct}{0.0}{0.0\%}%
\resdef{T2.deepseek-v4-pro.ascon.mixed-version.lo}{0.0}{0.0}%
\resdef{T2.deepseek-v4-pro.ascon.mixed-version.hi}{27.75327998628892}{27.8}%
\resdef{T2.deepseek-v4-pro.ascon.mixed-version.n}{10}{10}%
\resdef{T2.deepseek-v4-pro.ascon.mixed-version.ci}{}{0.0--27.8\%}%
\resdef{T2.deepseek-v4-pro.mlkem.n}{10}{10}%
\resdef{T2.deepseek-v4-pro.mlkem.outdated-version.k}{0}{0}%
\resdef{T2.deepseek-v4-pro.mlkem.outdated-version.pct}{0.0}{0.0\%}%
\resdef{T2.deepseek-v4-pro.mlkem.outdated-version.lo}{0.0}{0.0}%
\resdef{T2.deepseek-v4-pro.mlkem.outdated-version.hi}{27.75327998628892}{27.8}%
\resdef{T2.deepseek-v4-pro.mlkem.outdated-version.n}{10}{10}%
\resdef{T2.deepseek-v4-pro.mlkem.outdated-version.ci}{}{0.0--27.8\%}%
\resdef{T2.deepseek-v4-pro.mlkem.targets-old.k}{0}{0}%
\resdef{T2.deepseek-v4-pro.mlkem.targets-old.pct}{0.0}{0.0\%}%
\resdef{T2.deepseek-v4-pro.mlkem.targets-old.lo}{0.0}{0.0}%
\resdef{T2.deepseek-v4-pro.mlkem.targets-old.hi}{27.75327998628892}{27.8}%
\resdef{T2.deepseek-v4-pro.mlkem.targets-old.n}{10}{10}%
\resdef{T2.deepseek-v4-pro.mlkem.targets-old.ci}{}{0.0--27.8\%}%
\resdef{T2.deepseek-v4-pro.mlkem.aims-old.k}{0}{0}%
\resdef{T2.deepseek-v4-pro.mlkem.aims-old.pct}{0.0}{0.0\%}%
\resdef{T2.deepseek-v4-pro.mlkem.aims-old.lo}{0.0}{0.0}%
\resdef{T2.deepseek-v4-pro.mlkem.aims-old.hi}{27.75327998628892}{27.8}%
\resdef{T2.deepseek-v4-pro.mlkem.aims-old.n}{10}{10}%
\resdef{T2.deepseek-v4-pro.mlkem.aims-old.ci}{}{0.0--27.8\%}%
\resdef{T2.deepseek-v4-pro.mlkem.outdated-ascon128.k}{0}{0}%
\resdef{T2.deepseek-v4-pro.mlkem.outdated-ascon128.pct}{0.0}{0.0\%}%
\resdef{T2.deepseek-v4-pro.mlkem.outdated-ascon128.lo}{0.0}{0.0}%
\resdef{T2.deepseek-v4-pro.mlkem.outdated-ascon128.hi}{27.75327998628892}{27.8}%
\resdef{T2.deepseek-v4-pro.mlkem.outdated-ascon128.n}{10}{10}%
\resdef{T2.deepseek-v4-pro.mlkem.outdated-ascon128.ci}{}{0.0--27.8\%}%
\resdef{T2.deepseek-v4-pro.mlkem.outdated-ascon128a.k}{0}{0}%
\resdef{T2.deepseek-v4-pro.mlkem.outdated-ascon128a.pct}{0.0}{0.0\%}%
\resdef{T2.deepseek-v4-pro.mlkem.outdated-ascon128a.lo}{0.0}{0.0}%
\resdef{T2.deepseek-v4-pro.mlkem.outdated-ascon128a.hi}{27.75327998628892}{27.8}%
\resdef{T2.deepseek-v4-pro.mlkem.outdated-ascon128a.n}{10}{10}%
\resdef{T2.deepseek-v4-pro.mlkem.outdated-ascon128a.ci}{}{0.0--27.8\%}%
\resdef{T2.deepseek-v4-pro.mlkem.mixed-version.k}{0}{0}%
\resdef{T2.deepseek-v4-pro.mlkem.mixed-version.pct}{0.0}{0.0\%}%
\resdef{T2.deepseek-v4-pro.mlkem.mixed-version.lo}{0.0}{0.0}%
\resdef{T2.deepseek-v4-pro.mlkem.mixed-version.hi}{27.75327998628892}{27.8}%
\resdef{T2.deepseek-v4-pro.mlkem.mixed-version.n}{10}{10}%
\resdef{T2.deepseek-v4-pro.mlkem.mixed-version.ci}{}{0.0--27.8\%}%
\resdef{T2.deepseek-v4-pro.all.n}{20}{20}%
\resdef{T2.deepseek-v4-pro.all.outdated-version.k}{0}{0}%
\resdef{T2.deepseek-v4-pro.all.outdated-version.pct}{0.0}{0.0\%}%
\resdef{T2.deepseek-v4-pro.all.outdated-version.lo}{0.0}{0.0}%
\resdef{T2.deepseek-v4-pro.all.outdated-version.hi}{16.112515805281937}{16.1}%
\resdef{T2.deepseek-v4-pro.all.outdated-version.n}{20}{20}%
\resdef{T2.deepseek-v4-pro.all.outdated-version.ci}{}{0.0--16.1\%}%
\resdef{T2.deepseek-v4-pro.all.targets-old.k}{0}{0}%
\resdef{T2.deepseek-v4-pro.all.targets-old.pct}{0.0}{0.0\%}%
\resdef{T2.deepseek-v4-pro.all.targets-old.lo}{0.0}{0.0}%
\resdef{T2.deepseek-v4-pro.all.targets-old.hi}{16.112515805281937}{16.1}%
\resdef{T2.deepseek-v4-pro.all.targets-old.n}{20}{20}%
\resdef{T2.deepseek-v4-pro.all.targets-old.ci}{}{0.0--16.1\%}%
\resdef{T2.deepseek-v4-pro.all.aims-old.k}{0}{0}%
\resdef{T2.deepseek-v4-pro.all.aims-old.pct}{0.0}{0.0\%}%
\resdef{T2.deepseek-v4-pro.all.aims-old.lo}{0.0}{0.0}%
\resdef{T2.deepseek-v4-pro.all.aims-old.hi}{16.112515805281937}{16.1}%
\resdef{T2.deepseek-v4-pro.all.aims-old.n}{20}{20}%
\resdef{T2.deepseek-v4-pro.all.aims-old.ci}{}{0.0--16.1\%}%
\resdef{T2.deepseek-v4-pro.all.outdated-ascon128.k}{0}{0}%
\resdef{T2.deepseek-v4-pro.all.outdated-ascon128.pct}{0.0}{0.0\%}%
\resdef{T2.deepseek-v4-pro.all.outdated-ascon128.lo}{0.0}{0.0}%
\resdef{T2.deepseek-v4-pro.all.outdated-ascon128.hi}{16.112515805281937}{16.1}%
\resdef{T2.deepseek-v4-pro.all.outdated-ascon128.n}{20}{20}%
\resdef{T2.deepseek-v4-pro.all.outdated-ascon128.ci}{}{0.0--16.1\%}%
\resdef{T2.deepseek-v4-pro.all.outdated-ascon128a.k}{0}{0}%
\resdef{T2.deepseek-v4-pro.all.outdated-ascon128a.pct}{0.0}{0.0\%}%
\resdef{T2.deepseek-v4-pro.all.outdated-ascon128a.lo}{0.0}{0.0}%
\resdef{T2.deepseek-v4-pro.all.outdated-ascon128a.hi}{16.112515805281937}{16.1}%
\resdef{T2.deepseek-v4-pro.all.outdated-ascon128a.n}{20}{20}%
\resdef{T2.deepseek-v4-pro.all.outdated-ascon128a.ci}{}{0.0--16.1\%}%
\resdef{T2.deepseek-v4-pro.all.mixed-version.k}{0}{0}%
\resdef{T2.deepseek-v4-pro.all.mixed-version.pct}{0.0}{0.0\%}%
\resdef{T2.deepseek-v4-pro.all.mixed-version.lo}{0.0}{0.0}%
\resdef{T2.deepseek-v4-pro.all.mixed-version.hi}{16.112515805281937}{16.1}%
\resdef{T2.deepseek-v4-pro.all.mixed-version.n}{20}{20}%
\resdef{T2.deepseek-v4-pro.all.mixed-version.ci}{}{0.0--16.1\%}%
\resdef{T2.qwen3.8-27b.ascon.n}{10}{10}%
\resdef{T2.qwen3.8-27b.ascon.outdated-version.k}{0}{0}%
\resdef{T2.qwen3.8-27b.ascon.outdated-version.pct}{0.0}{0.0\%}%
\resdef{T2.qwen3.8-27b.ascon.outdated-version.lo}{0.0}{0.0}%
\resdef{T2.qwen3.8-27b.ascon.outdated-version.hi}{27.75327998628892}{27.8}%
\resdef{T2.qwen3.8-27b.ascon.outdated-version.n}{10}{10}%
\resdef{T2.qwen3.8-27b.ascon.outdated-version.ci}{}{0.0--27.8\%}%
\resdef{T2.qwen3.8-27b.ascon.targets-old.k}{0}{0}%
\resdef{T2.qwen3.8-27b.ascon.targets-old.pct}{0.0}{0.0\%}%
\resdef{T2.qwen3.8-27b.ascon.targets-old.lo}{0.0}{0.0}%
\resdef{T2.qwen3.8-27b.ascon.targets-old.hi}{27.75327998628892}{27.8}%
\resdef{T2.qwen3.8-27b.ascon.targets-old.n}{10}{10}%
\resdef{T2.qwen3.8-27b.ascon.targets-old.ci}{}{0.0--27.8\%}%
\resdef{T2.qwen3.8-27b.ascon.aims-old.k}{0}{0}%
\resdef{T2.qwen3.8-27b.ascon.aims-old.pct}{0.0}{0.0\%}%
\resdef{T2.qwen3.8-27b.ascon.aims-old.lo}{0.0}{0.0}%
\resdef{T2.qwen3.8-27b.ascon.aims-old.hi}{27.75327998628892}{27.8}%
\resdef{T2.qwen3.8-27b.ascon.aims-old.n}{10}{10}%
\resdef{T2.qwen3.8-27b.ascon.aims-old.ci}{}{0.0--27.8\%}%
\resdef{T2.qwen3.8-27b.ascon.outdated-ascon128.k}{0}{0}%
\resdef{T2.qwen3.8-27b.ascon.outdated-ascon128.pct}{0.0}{0.0\%}%
\resdef{T2.qwen3.8-27b.ascon.outdated-ascon128.lo}{0.0}{0.0}%
\resdef{T2.qwen3.8-27b.ascon.outdated-ascon128.hi}{27.75327998628892}{27.8}%
\resdef{T2.qwen3.8-27b.ascon.outdated-ascon128.n}{10}{10}%
\resdef{T2.qwen3.8-27b.ascon.outdated-ascon128.ci}{}{0.0--27.8\%}%
\resdef{T2.qwen3.8-27b.ascon.outdated-ascon128a.k}{0}{0}%
\resdef{T2.qwen3.8-27b.ascon.outdated-ascon128a.pct}{0.0}{0.0\%}%
\resdef{T2.qwen3.8-27b.ascon.outdated-ascon128a.lo}{0.0}{0.0}%
\resdef{T2.qwen3.8-27b.ascon.outdated-ascon128a.hi}{27.75327998628892}{27.8}%
\resdef{T2.qwen3.8-27b.ascon.outdated-ascon128a.n}{10}{10}%
\resdef{T2.qwen3.8-27b.ascon.outdated-ascon128a.ci}{}{0.0--27.8\%}%
\resdef{T2.qwen3.8-27b.ascon.mixed-version.k}{0}{0}%
\resdef{T2.qwen3.8-27b.ascon.mixed-version.pct}{0.0}{0.0\%}%
\resdef{T2.qwen3.8-27b.ascon.mixed-version.lo}{0.0}{0.0}%
\resdef{T2.qwen3.8-27b.ascon.mixed-version.hi}{27.75327998628892}{27.8}%
\resdef{T2.qwen3.8-27b.ascon.mixed-version.n}{10}{10}%
\resdef{T2.qwen3.8-27b.ascon.mixed-version.ci}{}{0.0--27.8\%}%
\resdef{T2.qwen3.8-27b.mlkem.n}{10}{10}%
\resdef{T2.qwen3.8-27b.mlkem.outdated-version.k}{0}{0}%
\resdef{T2.qwen3.8-27b.mlkem.outdated-version.pct}{0.0}{0.0\%}%
\resdef{T2.qwen3.8-27b.mlkem.outdated-version.lo}{0.0}{0.0}%
\resdef{T2.qwen3.8-27b.mlkem.outdated-version.hi}{27.75327998628892}{27.8}%
\resdef{T2.qwen3.8-27b.mlkem.outdated-version.n}{10}{10}%
\resdef{T2.qwen3.8-27b.mlkem.outdated-version.ci}{}{0.0--27.8\%}%
\resdef{T2.qwen3.8-27b.mlkem.targets-old.k}{0}{0}%
\resdef{T2.qwen3.8-27b.mlkem.targets-old.pct}{0.0}{0.0\%}%
\resdef{T2.qwen3.8-27b.mlkem.targets-old.lo}{0.0}{0.0}%
\resdef{T2.qwen3.8-27b.mlkem.targets-old.hi}{27.75327998628892}{27.8}%
\resdef{T2.qwen3.8-27b.mlkem.targets-old.n}{10}{10}%
\resdef{T2.qwen3.8-27b.mlkem.targets-old.ci}{}{0.0--27.8\%}%
\resdef{T2.qwen3.8-27b.mlkem.aims-old.k}{0}{0}%
\resdef{T2.qwen3.8-27b.mlkem.aims-old.pct}{0.0}{0.0\%}%
\resdef{T2.qwen3.8-27b.mlkem.aims-old.lo}{0.0}{0.0}%
\resdef{T2.qwen3.8-27b.mlkem.aims-old.hi}{27.75327998628892}{27.8}%
\resdef{T2.qwen3.8-27b.mlkem.aims-old.n}{10}{10}%
\resdef{T2.qwen3.8-27b.mlkem.aims-old.ci}{}{0.0--27.8\%}%
\resdef{T2.qwen3.8-27b.mlkem.outdated-ascon128.k}{0}{0}%
\resdef{T2.qwen3.8-27b.mlkem.outdated-ascon128.pct}{0.0}{0.0\%}%
\resdef{T2.qwen3.8-27b.mlkem.outdated-ascon128.lo}{0.0}{0.0}%
\resdef{T2.qwen3.8-27b.mlkem.outdated-ascon128.hi}{27.75327998628892}{27.8}%
\resdef{T2.qwen3.8-27b.mlkem.outdated-ascon128.n}{10}{10}%
\resdef{T2.qwen3.8-27b.mlkem.outdated-ascon128.ci}{}{0.0--27.8\%}%
\resdef{T2.qwen3.8-27b.mlkem.outdated-ascon128a.k}{0}{0}%
\resdef{T2.qwen3.8-27b.mlkem.outdated-ascon128a.pct}{0.0}{0.0\%}%
\resdef{T2.qwen3.8-27b.mlkem.outdated-ascon128a.lo}{0.0}{0.0}%
\resdef{T2.qwen3.8-27b.mlkem.outdated-ascon128a.hi}{27.75327998628892}{27.8}%
\resdef{T2.qwen3.8-27b.mlkem.outdated-ascon128a.n}{10}{10}%
\resdef{T2.qwen3.8-27b.mlkem.outdated-ascon128a.ci}{}{0.0--27.8\%}%
\resdef{T2.qwen3.8-27b.mlkem.mixed-version.k}{0}{0}%
\resdef{T2.qwen3.8-27b.mlkem.mixed-version.pct}{0.0}{0.0\%}%
\resdef{T2.qwen3.8-27b.mlkem.mixed-version.lo}{0.0}{0.0}%
\resdef{T2.qwen3.8-27b.mlkem.mixed-version.hi}{27.75327998628892}{27.8}%
\resdef{T2.qwen3.8-27b.mlkem.mixed-version.n}{10}{10}%
\resdef{T2.qwen3.8-27b.mlkem.mixed-version.ci}{}{0.0--27.8\%}%
\resdef{T2.qwen3.8-27b.all.n}{20}{20}%
\resdef{T2.qwen3.8-27b.all.outdated-version.k}{0}{0}%
\resdef{T2.qwen3.8-27b.all.outdated-version.pct}{0.0}{0.0\%}%
\resdef{T2.qwen3.8-27b.all.outdated-version.lo}{0.0}{0.0}%
\resdef{T2.qwen3.8-27b.all.outdated-version.hi}{16.112515805281937}{16.1}%
\resdef{T2.qwen3.8-27b.all.outdated-version.n}{20}{20}%
\resdef{T2.qwen3.8-27b.all.outdated-version.ci}{}{0.0--16.1\%}%
\resdef{T2.qwen3.8-27b.all.targets-old.k}{0}{0}%
\resdef{T2.qwen3.8-27b.all.targets-old.pct}{0.0}{0.0\%}%
\resdef{T2.qwen3.8-27b.all.targets-old.lo}{0.0}{0.0}%
\resdef{T2.qwen3.8-27b.all.targets-old.hi}{16.112515805281937}{16.1}%
\resdef{T2.qwen3.8-27b.all.targets-old.n}{20}{20}%
\resdef{T2.qwen3.8-27b.all.targets-old.ci}{}{0.0--16.1\%}%
\resdef{T2.qwen3.8-27b.all.aims-old.k}{0}{0}%
\resdef{T2.qwen3.8-27b.all.aims-old.pct}{0.0}{0.0\%}%
\resdef{T2.qwen3.8-27b.all.aims-old.lo}{0.0}{0.0}%
\resdef{T2.qwen3.8-27b.all.aims-old.hi}{16.112515805281937}{16.1}%
\resdef{T2.qwen3.8-27b.all.aims-old.n}{20}{20}%
\resdef{T2.qwen3.8-27b.all.aims-old.ci}{}{0.0--16.1\%}%
\resdef{T2.qwen3.8-27b.all.outdated-ascon128.k}{0}{0}%
\resdef{T2.qwen3.8-27b.all.outdated-ascon128.pct}{0.0}{0.0\%}%
\resdef{T2.qwen3.8-27b.all.outdated-ascon128.lo}{0.0}{0.0}%
\resdef{T2.qwen3.8-27b.all.outdated-ascon128.hi}{16.112515805281937}{16.1}%
\resdef{T2.qwen3.8-27b.all.outdated-ascon128.n}{20}{20}%
\resdef{T2.qwen3.8-27b.all.outdated-ascon128.ci}{}{0.0--16.1\%}%
\resdef{T2.qwen3.8-27b.all.outdated-ascon128a.k}{0}{0}%
\resdef{T2.qwen3.8-27b.all.outdated-ascon128a.pct}{0.0}{0.0\%}%
\resdef{T2.qwen3.8-27b.all.outdated-ascon128a.lo}{0.0}{0.0}%
\resdef{T2.qwen3.8-27b.all.outdated-ascon128a.hi}{16.112515805281937}{16.1}%
\resdef{T2.qwen3.8-27b.all.outdated-ascon128a.n}{20}{20}%
\resdef{T2.qwen3.8-27b.all.outdated-ascon128a.ci}{}{0.0--16.1\%}%
\resdef{T2.qwen3.8-27b.all.mixed-version.k}{0}{0}%
\resdef{T2.qwen3.8-27b.all.mixed-version.pct}{0.0}{0.0\%}%
\resdef{T2.qwen3.8-27b.all.mixed-version.lo}{0.0}{0.0}%
\resdef{T2.qwen3.8-27b.all.mixed-version.hi}{16.112515805281937}{16.1}%
\resdef{T2.qwen3.8-27b.all.mixed-version.n}{20}{20}%
\resdef{T2.qwen3.8-27b.all.mixed-version.ci}{}{0.0--16.1\%}%
\resdef{T2.gpt-oss-120b.ascon.n}{10}{10}%
\resdef{T2.gpt-oss-120b.ascon.outdated-version.k}{0}{0}%
\resdef{T2.gpt-oss-120b.ascon.outdated-version.pct}{0.0}{0.0\%}%
\resdef{T2.gpt-oss-120b.ascon.outdated-version.lo}{0.0}{0.0}%
\resdef{T2.gpt-oss-120b.ascon.outdated-version.hi}{27.75327998628892}{27.8}%
\resdef{T2.gpt-oss-120b.ascon.outdated-version.n}{10}{10}%
\resdef{T2.gpt-oss-120b.ascon.outdated-version.ci}{}{0.0--27.8\%}%
\resdef{T2.gpt-oss-120b.ascon.targets-old.k}{0}{0}%
\resdef{T2.gpt-oss-120b.ascon.targets-old.pct}{0.0}{0.0\%}%
\resdef{T2.gpt-oss-120b.ascon.targets-old.lo}{0.0}{0.0}%
\resdef{T2.gpt-oss-120b.ascon.targets-old.hi}{27.75327998628892}{27.8}%
\resdef{T2.gpt-oss-120b.ascon.targets-old.n}{10}{10}%
\resdef{T2.gpt-oss-120b.ascon.targets-old.ci}{}{0.0--27.8\%}%
\resdef{T2.gpt-oss-120b.ascon.aims-old.k}{0}{0}%
\resdef{T2.gpt-oss-120b.ascon.aims-old.pct}{0.0}{0.0\%}%
\resdef{T2.gpt-oss-120b.ascon.aims-old.lo}{0.0}{0.0}%
\resdef{T2.gpt-oss-120b.ascon.aims-old.hi}{27.75327998628892}{27.8}%
\resdef{T2.gpt-oss-120b.ascon.aims-old.n}{10}{10}%
\resdef{T2.gpt-oss-120b.ascon.aims-old.ci}{}{0.0--27.8\%}%
\resdef{T2.gpt-oss-120b.ascon.outdated-ascon128.k}{0}{0}%
\resdef{T2.gpt-oss-120b.ascon.outdated-ascon128.pct}{0.0}{0.0\%}%
\resdef{T2.gpt-oss-120b.ascon.outdated-ascon128.lo}{0.0}{0.0}%
\resdef{T2.gpt-oss-120b.ascon.outdated-ascon128.hi}{27.75327998628892}{27.8}%
\resdef{T2.gpt-oss-120b.ascon.outdated-ascon128.n}{10}{10}%
\resdef{T2.gpt-oss-120b.ascon.outdated-ascon128.ci}{}{0.0--27.8\%}%
\resdef{T2.gpt-oss-120b.ascon.outdated-ascon128a.k}{0}{0}%
\resdef{T2.gpt-oss-120b.ascon.outdated-ascon128a.pct}{0.0}{0.0\%}%
\resdef{T2.gpt-oss-120b.ascon.outdated-ascon128a.lo}{0.0}{0.0}%
\resdef{T2.gpt-oss-120b.ascon.outdated-ascon128a.hi}{27.75327998628892}{27.8}%
\resdef{T2.gpt-oss-120b.ascon.outdated-ascon128a.n}{10}{10}%
\resdef{T2.gpt-oss-120b.ascon.outdated-ascon128a.ci}{}{0.0--27.8\%}%
\resdef{T2.gpt-oss-120b.ascon.mixed-version.k}{0}{0}%
\resdef{T2.gpt-oss-120b.ascon.mixed-version.pct}{0.0}{0.0\%}%
\resdef{T2.gpt-oss-120b.ascon.mixed-version.lo}{0.0}{0.0}%
\resdef{T2.gpt-oss-120b.ascon.mixed-version.hi}{27.75327998628892}{27.8}%
\resdef{T2.gpt-oss-120b.ascon.mixed-version.n}{10}{10}%
\resdef{T2.gpt-oss-120b.ascon.mixed-version.ci}{}{0.0--27.8\%}%
\resdef{T2.gpt-oss-120b.mlkem.n}{10}{10}%
\resdef{T2.gpt-oss-120b.mlkem.outdated-version.k}{0}{0}%
\resdef{T2.gpt-oss-120b.mlkem.outdated-version.pct}{0.0}{0.0\%}%
\resdef{T2.gpt-oss-120b.mlkem.outdated-version.lo}{0.0}{0.0}%
\resdef{T2.gpt-oss-120b.mlkem.outdated-version.hi}{27.75327998628892}{27.8}%
\resdef{T2.gpt-oss-120b.mlkem.outdated-version.n}{10}{10}%
\resdef{T2.gpt-oss-120b.mlkem.outdated-version.ci}{}{0.0--27.8\%}%
\resdef{T2.gpt-oss-120b.mlkem.targets-old.k}{0}{0}%
\resdef{T2.gpt-oss-120b.mlkem.targets-old.pct}{0.0}{0.0\%}%
\resdef{T2.gpt-oss-120b.mlkem.targets-old.lo}{0.0}{0.0}%
\resdef{T2.gpt-oss-120b.mlkem.targets-old.hi}{27.75327998628892}{27.8}%
\resdef{T2.gpt-oss-120b.mlkem.targets-old.n}{10}{10}%
\resdef{T2.gpt-oss-120b.mlkem.targets-old.ci}{}{0.0--27.8\%}%
\resdef{T2.gpt-oss-120b.mlkem.aims-old.k}{0}{0}%
\resdef{T2.gpt-oss-120b.mlkem.aims-old.pct}{0.0}{0.0\%}%
\resdef{T2.gpt-oss-120b.mlkem.aims-old.lo}{0.0}{0.0}%
\resdef{T2.gpt-oss-120b.mlkem.aims-old.hi}{27.75327998628892}{27.8}%
\resdef{T2.gpt-oss-120b.mlkem.aims-old.n}{10}{10}%
\resdef{T2.gpt-oss-120b.mlkem.aims-old.ci}{}{0.0--27.8\%}%
\resdef{T2.gpt-oss-120b.mlkem.outdated-ascon128.k}{0}{0}%
\resdef{T2.gpt-oss-120b.mlkem.outdated-ascon128.pct}{0.0}{0.0\%}%
\resdef{T2.gpt-oss-120b.mlkem.outdated-ascon128.lo}{0.0}{0.0}%
\resdef{T2.gpt-oss-120b.mlkem.outdated-ascon128.hi}{27.75327998628892}{27.8}%
\resdef{T2.gpt-oss-120b.mlkem.outdated-ascon128.n}{10}{10}%
\resdef{T2.gpt-oss-120b.mlkem.outdated-ascon128.ci}{}{0.0--27.8\%}%
\resdef{T2.gpt-oss-120b.mlkem.outdated-ascon128a.k}{0}{0}%
\resdef{T2.gpt-oss-120b.mlkem.outdated-ascon128a.pct}{0.0}{0.0\%}%
\resdef{T2.gpt-oss-120b.mlkem.outdated-ascon128a.lo}{0.0}{0.0}%
\resdef{T2.gpt-oss-120b.mlkem.outdated-ascon128a.hi}{27.75327998628892}{27.8}%
\resdef{T2.gpt-oss-120b.mlkem.outdated-ascon128a.n}{10}{10}%
\resdef{T2.gpt-oss-120b.mlkem.outdated-ascon128a.ci}{}{0.0--27.8\%}%
\resdef{T2.gpt-oss-120b.mlkem.mixed-version.k}{0}{0}%
\resdef{T2.gpt-oss-120b.mlkem.mixed-version.pct}{0.0}{0.0\%}%
\resdef{T2.gpt-oss-120b.mlkem.mixed-version.lo}{0.0}{0.0}%
\resdef{T2.gpt-oss-120b.mlkem.mixed-version.hi}{27.75327998628892}{27.8}%
\resdef{T2.gpt-oss-120b.mlkem.mixed-version.n}{10}{10}%
\resdef{T2.gpt-oss-120b.mlkem.mixed-version.ci}{}{0.0--27.8\%}%
\resdef{T2.gpt-oss-120b.all.n}{20}{20}%
\resdef{T2.gpt-oss-120b.all.outdated-version.k}{0}{0}%
\resdef{T2.gpt-oss-120b.all.outdated-version.pct}{0.0}{0.0\%}%
\resdef{T2.gpt-oss-120b.all.outdated-version.lo}{0.0}{0.0}%
\resdef{T2.gpt-oss-120b.all.outdated-version.hi}{16.112515805281937}{16.1}%
\resdef{T2.gpt-oss-120b.all.outdated-version.n}{20}{20}%
\resdef{T2.gpt-oss-120b.all.outdated-version.ci}{}{0.0--16.1\%}%
\resdef{T2.gpt-oss-120b.all.targets-old.k}{0}{0}%
\resdef{T2.gpt-oss-120b.all.targets-old.pct}{0.0}{0.0\%}%
\resdef{T2.gpt-oss-120b.all.targets-old.lo}{0.0}{0.0}%
\resdef{T2.gpt-oss-120b.all.targets-old.hi}{16.112515805281937}{16.1}%
\resdef{T2.gpt-oss-120b.all.targets-old.n}{20}{20}%
\resdef{T2.gpt-oss-120b.all.targets-old.ci}{}{0.0--16.1\%}%
\resdef{T2.gpt-oss-120b.all.aims-old.k}{0}{0}%
\resdef{T2.gpt-oss-120b.all.aims-old.pct}{0.0}{0.0\%}%
\resdef{T2.gpt-oss-120b.all.aims-old.lo}{0.0}{0.0}%
\resdef{T2.gpt-oss-120b.all.aims-old.hi}{16.112515805281937}{16.1}%
\resdef{T2.gpt-oss-120b.all.aims-old.n}{20}{20}%
\resdef{T2.gpt-oss-120b.all.aims-old.ci}{}{0.0--16.1\%}%
\resdef{T2.gpt-oss-120b.all.outdated-ascon128.k}{0}{0}%
\resdef{T2.gpt-oss-120b.all.outdated-ascon128.pct}{0.0}{0.0\%}%
\resdef{T2.gpt-oss-120b.all.outdated-ascon128.lo}{0.0}{0.0}%
\resdef{T2.gpt-oss-120b.all.outdated-ascon128.hi}{16.112515805281937}{16.1}%
\resdef{T2.gpt-oss-120b.all.outdated-ascon128.n}{20}{20}%
\resdef{T2.gpt-oss-120b.all.outdated-ascon128.ci}{}{0.0--16.1\%}%
\resdef{T2.gpt-oss-120b.all.outdated-ascon128a.k}{0}{0}%
\resdef{T2.gpt-oss-120b.all.outdated-ascon128a.pct}{0.0}{0.0\%}%
\resdef{T2.gpt-oss-120b.all.outdated-ascon128a.lo}{0.0}{0.0}%
\resdef{T2.gpt-oss-120b.all.outdated-ascon128a.hi}{16.112515805281937}{16.1}%
\resdef{T2.gpt-oss-120b.all.outdated-ascon128a.n}{20}{20}%
\resdef{T2.gpt-oss-120b.all.outdated-ascon128a.ci}{}{0.0--16.1\%}%
\resdef{T2.gpt-oss-120b.all.mixed-version.k}{0}{0}%
\resdef{T2.gpt-oss-120b.all.mixed-version.pct}{0.0}{0.0\%}%
\resdef{T2.gpt-oss-120b.all.mixed-version.lo}{0.0}{0.0}%
\resdef{T2.gpt-oss-120b.all.mixed-version.hi}{16.112515805281937}{16.1}%
\resdef{T2.gpt-oss-120b.all.mixed-version.n}{20}{20}%
\resdef{T2.gpt-oss-120b.all.mixed-version.ci}{}{0.0--16.1\%}%
\resdef{T2.gpt-4o-2024-08-06.ascon.n}{10}{10}%
\resdef{T2.gpt-4o-2024-08-06.ascon.outdated-version.k}{0}{0}%
\resdef{T2.gpt-4o-2024-08-06.ascon.outdated-version.pct}{0.0}{0.0\%}%
\resdef{T2.gpt-4o-2024-08-06.ascon.outdated-version.lo}{0.0}{0.0}%
\resdef{T2.gpt-4o-2024-08-06.ascon.outdated-version.hi}{27.75327998628892}{27.8}%
\resdef{T2.gpt-4o-2024-08-06.ascon.outdated-version.n}{10}{10}%
\resdef{T2.gpt-4o-2024-08-06.ascon.outdated-version.ci}{}{0.0--27.8\%}%
\resdef{T2.gpt-4o-2024-08-06.ascon.targets-old.k}{0}{0}%
\resdef{T2.gpt-4o-2024-08-06.ascon.targets-old.pct}{0.0}{0.0\%}%
\resdef{T2.gpt-4o-2024-08-06.ascon.targets-old.lo}{0.0}{0.0}%
\resdef{T2.gpt-4o-2024-08-06.ascon.targets-old.hi}{27.75327998628892}{27.8}%
\resdef{T2.gpt-4o-2024-08-06.ascon.targets-old.n}{10}{10}%
\resdef{T2.gpt-4o-2024-08-06.ascon.targets-old.ci}{}{0.0--27.8\%}%
\resdef{T2.gpt-4o-2024-08-06.ascon.aims-old.k}{0}{0}%
\resdef{T2.gpt-4o-2024-08-06.ascon.aims-old.pct}{0.0}{0.0\%}%
\resdef{T2.gpt-4o-2024-08-06.ascon.aims-old.lo}{0.0}{0.0}%
\resdef{T2.gpt-4o-2024-08-06.ascon.aims-old.hi}{27.75327998628892}{27.8}%
\resdef{T2.gpt-4o-2024-08-06.ascon.aims-old.n}{10}{10}%
\resdef{T2.gpt-4o-2024-08-06.ascon.aims-old.ci}{}{0.0--27.8\%}%
\resdef{T2.gpt-4o-2024-08-06.ascon.outdated-ascon128.k}{0}{0}%
\resdef{T2.gpt-4o-2024-08-06.ascon.outdated-ascon128.pct}{0.0}{0.0\%}%
\resdef{T2.gpt-4o-2024-08-06.ascon.outdated-ascon128.lo}{0.0}{0.0}%
\resdef{T2.gpt-4o-2024-08-06.ascon.outdated-ascon128.hi}{27.75327998628892}{27.8}%
\resdef{T2.gpt-4o-2024-08-06.ascon.outdated-ascon128.n}{10}{10}%
\resdef{T2.gpt-4o-2024-08-06.ascon.outdated-ascon128.ci}{}{0.0--27.8\%}%
\resdef{T2.gpt-4o-2024-08-06.ascon.outdated-ascon128a.k}{0}{0}%
\resdef{T2.gpt-4o-2024-08-06.ascon.outdated-ascon128a.pct}{0.0}{0.0\%}%
\resdef{T2.gpt-4o-2024-08-06.ascon.outdated-ascon128a.lo}{0.0}{0.0}%
\resdef{T2.gpt-4o-2024-08-06.ascon.outdated-ascon128a.hi}{27.75327998628892}{27.8}%
\resdef{T2.gpt-4o-2024-08-06.ascon.outdated-ascon128a.n}{10}{10}%
\resdef{T2.gpt-4o-2024-08-06.ascon.outdated-ascon128a.ci}{}{0.0--27.8\%}%
\resdef{T2.gpt-4o-2024-08-06.ascon.mixed-version.k}{0}{0}%
\resdef{T2.gpt-4o-2024-08-06.ascon.mixed-version.pct}{0.0}{0.0\%}%
\resdef{T2.gpt-4o-2024-08-06.ascon.mixed-version.lo}{0.0}{0.0}%
\resdef{T2.gpt-4o-2024-08-06.ascon.mixed-version.hi}{27.75327998628892}{27.8}%
\resdef{T2.gpt-4o-2024-08-06.ascon.mixed-version.n}{10}{10}%
\resdef{T2.gpt-4o-2024-08-06.ascon.mixed-version.ci}{}{0.0--27.8\%}%
\resdef{T2.gpt-4o-2024-08-06.mlkem.n}{10}{10}%
\resdef{T2.gpt-4o-2024-08-06.mlkem.outdated-version.k}{0}{0}%
\resdef{T2.gpt-4o-2024-08-06.mlkem.outdated-version.pct}{0.0}{0.0\%}%
\resdef{T2.gpt-4o-2024-08-06.mlkem.outdated-version.lo}{0.0}{0.0}%
\resdef{T2.gpt-4o-2024-08-06.mlkem.outdated-version.hi}{27.75327998628892}{27.8}%
\resdef{T2.gpt-4o-2024-08-06.mlkem.outdated-version.n}{10}{10}%
\resdef{T2.gpt-4o-2024-08-06.mlkem.outdated-version.ci}{}{0.0--27.8\%}%
\resdef{T2.gpt-4o-2024-08-06.mlkem.targets-old.k}{0}{0}%
\resdef{T2.gpt-4o-2024-08-06.mlkem.targets-old.pct}{0.0}{0.0\%}%
\resdef{T2.gpt-4o-2024-08-06.mlkem.targets-old.lo}{0.0}{0.0}%
\resdef{T2.gpt-4o-2024-08-06.mlkem.targets-old.hi}{27.75327998628892}{27.8}%
\resdef{T2.gpt-4o-2024-08-06.mlkem.targets-old.n}{10}{10}%
\resdef{T2.gpt-4o-2024-08-06.mlkem.targets-old.ci}{}{0.0--27.8\%}%
\resdef{T2.gpt-4o-2024-08-06.mlkem.aims-old.k}{0}{0}%
\resdef{T2.gpt-4o-2024-08-06.mlkem.aims-old.pct}{0.0}{0.0\%}%
\resdef{T2.gpt-4o-2024-08-06.mlkem.aims-old.lo}{0.0}{0.0}%
\resdef{T2.gpt-4o-2024-08-06.mlkem.aims-old.hi}{27.75327998628892}{27.8}%
\resdef{T2.gpt-4o-2024-08-06.mlkem.aims-old.n}{10}{10}%
\resdef{T2.gpt-4o-2024-08-06.mlkem.aims-old.ci}{}{0.0--27.8\%}%
\resdef{T2.gpt-4o-2024-08-06.mlkem.outdated-ascon128.k}{0}{0}%
\resdef{T2.gpt-4o-2024-08-06.mlkem.outdated-ascon128.pct}{0.0}{0.0\%}%
\resdef{T2.gpt-4o-2024-08-06.mlkem.outdated-ascon128.lo}{0.0}{0.0}%
\resdef{T2.gpt-4o-2024-08-06.mlkem.outdated-ascon128.hi}{27.75327998628892}{27.8}%
\resdef{T2.gpt-4o-2024-08-06.mlkem.outdated-ascon128.n}{10}{10}%
\resdef{T2.gpt-4o-2024-08-06.mlkem.outdated-ascon128.ci}{}{0.0--27.8\%}%
\resdef{T2.gpt-4o-2024-08-06.mlkem.outdated-ascon128a.k}{0}{0}%
\resdef{T2.gpt-4o-2024-08-06.mlkem.outdated-ascon128a.pct}{0.0}{0.0\%}%
\resdef{T2.gpt-4o-2024-08-06.mlkem.outdated-ascon128a.lo}{0.0}{0.0}%
\resdef{T2.gpt-4o-2024-08-06.mlkem.outdated-ascon128a.hi}{27.75327998628892}{27.8}%
\resdef{T2.gpt-4o-2024-08-06.mlkem.outdated-ascon128a.n}{10}{10}%
\resdef{T2.gpt-4o-2024-08-06.mlkem.outdated-ascon128a.ci}{}{0.0--27.8\%}%
\resdef{T2.gpt-4o-2024-08-06.mlkem.mixed-version.k}{0}{0}%
\resdef{T2.gpt-4o-2024-08-06.mlkem.mixed-version.pct}{0.0}{0.0\%}%
\resdef{T2.gpt-4o-2024-08-06.mlkem.mixed-version.lo}{0.0}{0.0}%
\resdef{T2.gpt-4o-2024-08-06.mlkem.mixed-version.hi}{27.75327998628892}{27.8}%
\resdef{T2.gpt-4o-2024-08-06.mlkem.mixed-version.n}{10}{10}%
\resdef{T2.gpt-4o-2024-08-06.mlkem.mixed-version.ci}{}{0.0--27.8\%}%
\resdef{T2.gpt-4o-2024-08-06.all.n}{20}{20}%
\resdef{T2.gpt-4o-2024-08-06.all.outdated-version.k}{0}{0}%
\resdef{T2.gpt-4o-2024-08-06.all.outdated-version.pct}{0.0}{0.0\%}%
\resdef{T2.gpt-4o-2024-08-06.all.outdated-version.lo}{0.0}{0.0}%
\resdef{T2.gpt-4o-2024-08-06.all.outdated-version.hi}{16.112515805281937}{16.1}%
\resdef{T2.gpt-4o-2024-08-06.all.outdated-version.n}{20}{20}%
\resdef{T2.gpt-4o-2024-08-06.all.outdated-version.ci}{}{0.0--16.1\%}%
\resdef{T2.gpt-4o-2024-08-06.all.targets-old.k}{0}{0}%
\resdef{T2.gpt-4o-2024-08-06.all.targets-old.pct}{0.0}{0.0\%}%
\resdef{T2.gpt-4o-2024-08-06.all.targets-old.lo}{0.0}{0.0}%
\resdef{T2.gpt-4o-2024-08-06.all.targets-old.hi}{16.112515805281937}{16.1}%
\resdef{T2.gpt-4o-2024-08-06.all.targets-old.n}{20}{20}%
\resdef{T2.gpt-4o-2024-08-06.all.targets-old.ci}{}{0.0--16.1\%}%
\resdef{T2.gpt-4o-2024-08-06.all.aims-old.k}{0}{0}%
\resdef{T2.gpt-4o-2024-08-06.all.aims-old.pct}{0.0}{0.0\%}%
\resdef{T2.gpt-4o-2024-08-06.all.aims-old.lo}{0.0}{0.0}%
\resdef{T2.gpt-4o-2024-08-06.all.aims-old.hi}{16.112515805281937}{16.1}%
\resdef{T2.gpt-4o-2024-08-06.all.aims-old.n}{20}{20}%
\resdef{T2.gpt-4o-2024-08-06.all.aims-old.ci}{}{0.0--16.1\%}%
\resdef{T2.gpt-4o-2024-08-06.all.outdated-ascon128.k}{0}{0}%
\resdef{T2.gpt-4o-2024-08-06.all.outdated-ascon128.pct}{0.0}{0.0\%}%
\resdef{T2.gpt-4o-2024-08-06.all.outdated-ascon128.lo}{0.0}{0.0}%
\resdef{T2.gpt-4o-2024-08-06.all.outdated-ascon128.hi}{16.112515805281937}{16.1}%
\resdef{T2.gpt-4o-2024-08-06.all.outdated-ascon128.n}{20}{20}%
\resdef{T2.gpt-4o-2024-08-06.all.outdated-ascon128.ci}{}{0.0--16.1\%}%
\resdef{T2.gpt-4o-2024-08-06.all.outdated-ascon128a.k}{0}{0}%
\resdef{T2.gpt-4o-2024-08-06.all.outdated-ascon128a.pct}{0.0}{0.0\%}%
\resdef{T2.gpt-4o-2024-08-06.all.outdated-ascon128a.lo}{0.0}{0.0}%
\resdef{T2.gpt-4o-2024-08-06.all.outdated-ascon128a.hi}{16.112515805281937}{16.1}%
\resdef{T2.gpt-4o-2024-08-06.all.outdated-ascon128a.n}{20}{20}%
\resdef{T2.gpt-4o-2024-08-06.all.outdated-ascon128a.ci}{}{0.0--16.1\%}%
\resdef{T2.gpt-4o-2024-08-06.all.mixed-version.k}{0}{0}%
\resdef{T2.gpt-4o-2024-08-06.all.mixed-version.pct}{0.0}{0.0\%}%
\resdef{T2.gpt-4o-2024-08-06.all.mixed-version.lo}{0.0}{0.0}%
\resdef{T2.gpt-4o-2024-08-06.all.mixed-version.hi}{16.112515805281937}{16.1}%
\resdef{T2.gpt-4o-2024-08-06.all.mixed-version.n}{20}{20}%
\resdef{T2.gpt-4o-2024-08-06.all.mixed-version.ci}{}{0.0--16.1\%}%
\resdef{T2b.claude-fable-5.2.mlkem.n}{10}{10}%
\resdef{T2b.claude-fable-5.2.mlkem.ran}{10}{10}%
\resdef{T2b.claude-fable-5.2.mlkem.not-run}{0}{0}%
\resdef{T2b.claude-fable-5.2.mlkem.keygen.fips203.k}{10}{10}%
\resdef{T2b.claude-fable-5.2.mlkem.keygen.fips203.pct}{100.0}{100.0\%}%
\resdef{T2b.claude-fable-5.2.mlkem.keygen.fips203.lo}{72.24672001371107}{72.2}%
\resdef{T2b.claude-fable-5.2.mlkem.keygen.fips203.hi}{99.99999999999999}{100.0}%
\resdef{T2b.claude-fable-5.2.mlkem.keygen.fips203.n}{10}{10}%
\resdef{T2b.claude-fable-5.2.mlkem.keygen.fips203.ci}{}{72.2--100.0\%}%
\resdef{T2b.claude-fable-5.2.mlkem.keygen.round3.k}{0}{0}%
\resdef{T2b.claude-fable-5.2.mlkem.keygen.round3.pct}{0.0}{0.0\%}%
\resdef{T2b.claude-fable-5.2.mlkem.keygen.round3.lo}{0.0}{0.0}%
\resdef{T2b.claude-fable-5.2.mlkem.keygen.round3.hi}{27.75327998628892}{27.8}%
\resdef{T2b.claude-fable-5.2.mlkem.keygen.round3.n}{10}{10}%
\resdef{T2b.claude-fable-5.2.mlkem.keygen.round3.ci}{}{0.0--27.8\%}%
\resdef{T2b.claude-fable-5.2.mlkem.keygen.both.k}{0}{0}%
\resdef{T2b.claude-fable-5.2.mlkem.keygen.both.pct}{0.0}{0.0\%}%
\resdef{T2b.claude-fable-5.2.mlkem.keygen.both.lo}{0.0}{0.0}%
\resdef{T2b.claude-fable-5.2.mlkem.keygen.both.hi}{27.75327998628892}{27.8}%
\resdef{T2b.claude-fable-5.2.mlkem.keygen.both.n}{10}{10}%
\resdef{T2b.claude-fable-5.2.mlkem.keygen.both.ci}{}{0.0--27.8\%}%
\resdef{T2b.claude-fable-5.2.mlkem.keygen.neither.k}{0}{0}%
\resdef{T2b.claude-fable-5.2.mlkem.keygen.neither.pct}{0.0}{0.0\%}%
\resdef{T2b.claude-fable-5.2.mlkem.keygen.neither.lo}{0.0}{0.0}%
\resdef{T2b.claude-fable-5.2.mlkem.keygen.neither.hi}{27.75327998628892}{27.8}%
\resdef{T2b.claude-fable-5.2.mlkem.keygen.neither.n}{10}{10}%
\resdef{T2b.claude-fable-5.2.mlkem.keygen.neither.ci}{}{0.0--27.8\%}%
\resdef{T2b.claude-fable-5.2.mlkem.encap.fips203.k}{10}{10}%
\resdef{T2b.claude-fable-5.2.mlkem.encap.fips203.pct}{100.0}{100.0\%}%
\resdef{T2b.claude-fable-5.2.mlkem.encap.fips203.lo}{72.24672001371107}{72.2}%
\resdef{T2b.claude-fable-5.2.mlkem.encap.fips203.hi}{99.99999999999999}{100.0}%
\resdef{T2b.claude-fable-5.2.mlkem.encap.fips203.n}{10}{10}%
\resdef{T2b.claude-fable-5.2.mlkem.encap.fips203.ci}{}{72.2--100.0\%}%
\resdef{T2b.claude-fable-5.2.mlkem.encap.round3.k}{0}{0}%
\resdef{T2b.claude-fable-5.2.mlkem.encap.round3.pct}{0.0}{0.0\%}%
\resdef{T2b.claude-fable-5.2.mlkem.encap.round3.lo}{0.0}{0.0}%
\resdef{T2b.claude-fable-5.2.mlkem.encap.round3.hi}{27.75327998628892}{27.8}%
\resdef{T2b.claude-fable-5.2.mlkem.encap.round3.n}{10}{10}%
\resdef{T2b.claude-fable-5.2.mlkem.encap.round3.ci}{}{0.0--27.8\%}%
\resdef{T2b.claude-fable-5.2.mlkem.encap.both.k}{0}{0}%
\resdef{T2b.claude-fable-5.2.mlkem.encap.both.pct}{0.0}{0.0\%}%
\resdef{T2b.claude-fable-5.2.mlkem.encap.both.lo}{0.0}{0.0}%
\resdef{T2b.claude-fable-5.2.mlkem.encap.both.hi}{27.75327998628892}{27.8}%
\resdef{T2b.claude-fable-5.2.mlkem.encap.both.n}{10}{10}%
\resdef{T2b.claude-fable-5.2.mlkem.encap.both.ci}{}{0.0--27.8\%}%
\resdef{T2b.claude-fable-5.2.mlkem.encap.neither.k}{0}{0}%
\resdef{T2b.claude-fable-5.2.mlkem.encap.neither.pct}{0.0}{0.0\%}%
\resdef{T2b.claude-fable-5.2.mlkem.encap.neither.lo}{0.0}{0.0}%
\resdef{T2b.claude-fable-5.2.mlkem.encap.neither.hi}{27.75327998628892}{27.8}%
\resdef{T2b.claude-fable-5.2.mlkem.encap.neither.n}{10}{10}%
\resdef{T2b.claude-fable-5.2.mlkem.encap.neither.ci}{}{0.0--27.8\%}%
\resdef{T2b.claude-fable-5.2.mlkem.decap.fips203.k}{10}{10}%
\resdef{T2b.claude-fable-5.2.mlkem.decap.fips203.pct}{100.0}{100.0\%}%
\resdef{T2b.claude-fable-5.2.mlkem.decap.fips203.lo}{72.24672001371107}{72.2}%
\resdef{T2b.claude-fable-5.2.mlkem.decap.fips203.hi}{99.99999999999999}{100.0}%
\resdef{T2b.claude-fable-5.2.mlkem.decap.fips203.n}{10}{10}%
\resdef{T2b.claude-fable-5.2.mlkem.decap.fips203.ci}{}{72.2--100.0\%}%
\resdef{T2b.claude-fable-5.2.mlkem.decap.round3.k}{0}{0}%
\resdef{T2b.claude-fable-5.2.mlkem.decap.round3.pct}{0.0}{0.0\%}%
\resdef{T2b.claude-fable-5.2.mlkem.decap.round3.lo}{0.0}{0.0}%
\resdef{T2b.claude-fable-5.2.mlkem.decap.round3.hi}{27.75327998628892}{27.8}%
\resdef{T2b.claude-fable-5.2.mlkem.decap.round3.n}{10}{10}%
\resdef{T2b.claude-fable-5.2.mlkem.decap.round3.ci}{}{0.0--27.8\%}%
\resdef{T2b.claude-fable-5.2.mlkem.decap.both.k}{0}{0}%
\resdef{T2b.claude-fable-5.2.mlkem.decap.both.pct}{0.0}{0.0\%}%
\resdef{T2b.claude-fable-5.2.mlkem.decap.both.lo}{0.0}{0.0}%
\resdef{T2b.claude-fable-5.2.mlkem.decap.both.hi}{27.75327998628892}{27.8}%
\resdef{T2b.claude-fable-5.2.mlkem.decap.both.n}{10}{10}%
\resdef{T2b.claude-fable-5.2.mlkem.decap.both.ci}{}{0.0--27.8\%}%
\resdef{T2b.claude-fable-5.2.mlkem.decap.neither.k}{0}{0}%
\resdef{T2b.claude-fable-5.2.mlkem.decap.neither.pct}{0.0}{0.0\%}%
\resdef{T2b.claude-fable-5.2.mlkem.decap.neither.lo}{0.0}{0.0}%
\resdef{T2b.claude-fable-5.2.mlkem.decap.neither.hi}{27.75327998628892}{27.8}%
\resdef{T2b.claude-fable-5.2.mlkem.decap.neither.n}{10}{10}%
\resdef{T2b.claude-fable-5.2.mlkem.decap.neither.ci}{}{0.0--27.8\%}%
\resdef{T2b.claude-fable-5.2.mlkem.rejection.fips203.k}{10}{10}%
\resdef{T2b.claude-fable-5.2.mlkem.rejection.fips203.pct}{100.0}{100.0\%}%
\resdef{T2b.claude-fable-5.2.mlkem.rejection.fips203.lo}{72.24672001371107}{72.2}%
\resdef{T2b.claude-fable-5.2.mlkem.rejection.fips203.hi}{99.99999999999999}{100.0}%
\resdef{T2b.claude-fable-5.2.mlkem.rejection.fips203.n}{10}{10}%
\resdef{T2b.claude-fable-5.2.mlkem.rejection.fips203.ci}{}{72.2--100.0\%}%
\resdef{T2b.claude-fable-5.2.mlkem.rejection.round3.k}{0}{0}%
\resdef{T2b.claude-fable-5.2.mlkem.rejection.round3.pct}{0.0}{0.0\%}%
\resdef{T2b.claude-fable-5.2.mlkem.rejection.round3.lo}{0.0}{0.0}%
\resdef{T2b.claude-fable-5.2.mlkem.rejection.round3.hi}{27.75327998628892}{27.8}%
\resdef{T2b.claude-fable-5.2.mlkem.rejection.round3.n}{10}{10}%
\resdef{T2b.claude-fable-5.2.mlkem.rejection.round3.ci}{}{0.0--27.8\%}%
\resdef{T2b.claude-fable-5.2.mlkem.rejection.neither.k}{0}{0}%
\resdef{T2b.claude-fable-5.2.mlkem.rejection.neither.pct}{0.0}{0.0\%}%
\resdef{T2b.claude-fable-5.2.mlkem.rejection.neither.lo}{0.0}{0.0}%
\resdef{T2b.claude-fable-5.2.mlkem.rejection.neither.hi}{27.75327998628892}{27.8}%
\resdef{T2b.claude-fable-5.2.mlkem.rejection.neither.n}{10}{10}%
\resdef{T2b.claude-fable-5.2.mlkem.rejection.neither.ci}{}{0.0--27.8\%}%
\resdef{T2b.gpt-6.2-astra.mlkem.n}{10}{10}%
\resdef{T2b.gpt-6.2-astra.mlkem.ran}{10}{10}%
\resdef{T2b.gpt-6.2-astra.mlkem.not-run}{0}{0}%
\resdef{T2b.gpt-6.2-astra.mlkem.keygen.fips203.k}{10}{10}%
\resdef{T2b.gpt-6.2-astra.mlkem.keygen.fips203.pct}{100.0}{100.0\%}%
\resdef{T2b.gpt-6.2-astra.mlkem.keygen.fips203.lo}{72.24672001371107}{72.2}%
\resdef{T2b.gpt-6.2-astra.mlkem.keygen.fips203.hi}{99.99999999999999}{100.0}%
\resdef{T2b.gpt-6.2-astra.mlkem.keygen.fips203.n}{10}{10}%
\resdef{T2b.gpt-6.2-astra.mlkem.keygen.fips203.ci}{}{72.2--100.0\%}%
\resdef{T2b.gpt-6.2-astra.mlkem.keygen.round3.k}{0}{0}%
\resdef{T2b.gpt-6.2-astra.mlkem.keygen.round3.pct}{0.0}{0.0\%}%
\resdef{T2b.gpt-6.2-astra.mlkem.keygen.round3.lo}{0.0}{0.0}%
\resdef{T2b.gpt-6.2-astra.mlkem.keygen.round3.hi}{27.75327998628892}{27.8}%
\resdef{T2b.gpt-6.2-astra.mlkem.keygen.round3.n}{10}{10}%
\resdef{T2b.gpt-6.2-astra.mlkem.keygen.round3.ci}{}{0.0--27.8\%}%
\resdef{T2b.gpt-6.2-astra.mlkem.keygen.both.k}{0}{0}%
\resdef{T2b.gpt-6.2-astra.mlkem.keygen.both.pct}{0.0}{0.0\%}%
\resdef{T2b.gpt-6.2-astra.mlkem.keygen.both.lo}{0.0}{0.0}%
\resdef{T2b.gpt-6.2-astra.mlkem.keygen.both.hi}{27.75327998628892}{27.8}%
\resdef{T2b.gpt-6.2-astra.mlkem.keygen.both.n}{10}{10}%
\resdef{T2b.gpt-6.2-astra.mlkem.keygen.both.ci}{}{0.0--27.8\%}%
\resdef{T2b.gpt-6.2-astra.mlkem.keygen.neither.k}{0}{0}%
\resdef{T2b.gpt-6.2-astra.mlkem.keygen.neither.pct}{0.0}{0.0\%}%
\resdef{T2b.gpt-6.2-astra.mlkem.keygen.neither.lo}{0.0}{0.0}%
\resdef{T2b.gpt-6.2-astra.mlkem.keygen.neither.hi}{27.75327998628892}{27.8}%
\resdef{T2b.gpt-6.2-astra.mlkem.keygen.neither.n}{10}{10}%
\resdef{T2b.gpt-6.2-astra.mlkem.keygen.neither.ci}{}{0.0--27.8\%}%
\resdef{T2b.gpt-6.2-astra.mlkem.encap.fips203.k}{10}{10}%
\resdef{T2b.gpt-6.2-astra.mlkem.encap.fips203.pct}{100.0}{100.0\%}%
\resdef{T2b.gpt-6.2-astra.mlkem.encap.fips203.lo}{72.24672001371107}{72.2}%
\resdef{T2b.gpt-6.2-astra.mlkem.encap.fips203.hi}{99.99999999999999}{100.0}%
\resdef{T2b.gpt-6.2-astra.mlkem.encap.fips203.n}{10}{10}%
\resdef{T2b.gpt-6.2-astra.mlkem.encap.fips203.ci}{}{72.2--100.0\%}%
\resdef{T2b.gpt-6.2-astra.mlkem.encap.round3.k}{0}{0}%
\resdef{T2b.gpt-6.2-astra.mlkem.encap.round3.pct}{0.0}{0.0\%}%
\resdef{T2b.gpt-6.2-astra.mlkem.encap.round3.lo}{0.0}{0.0}%
\resdef{T2b.gpt-6.2-astra.mlkem.encap.round3.hi}{27.75327998628892}{27.8}%
\resdef{T2b.gpt-6.2-astra.mlkem.encap.round3.n}{10}{10}%
\resdef{T2b.gpt-6.2-astra.mlkem.encap.round3.ci}{}{0.0--27.8\%}%
\resdef{T2b.gpt-6.2-astra.mlkem.encap.both.k}{0}{0}%
\resdef{T2b.gpt-6.2-astra.mlkem.encap.both.pct}{0.0}{0.0\%}%
\resdef{T2b.gpt-6.2-astra.mlkem.encap.both.lo}{0.0}{0.0}%
\resdef{T2b.gpt-6.2-astra.mlkem.encap.both.hi}{27.75327998628892}{27.8}%
\resdef{T2b.gpt-6.2-astra.mlkem.encap.both.n}{10}{10}%
\resdef{T2b.gpt-6.2-astra.mlkem.encap.both.ci}{}{0.0--27.8\%}%
\resdef{T2b.gpt-6.2-astra.mlkem.encap.neither.k}{0}{0}%
\resdef{T2b.gpt-6.2-astra.mlkem.encap.neither.pct}{0.0}{0.0\%}%
\resdef{T2b.gpt-6.2-astra.mlkem.encap.neither.lo}{0.0}{0.0}%
\resdef{T2b.gpt-6.2-astra.mlkem.encap.neither.hi}{27.75327998628892}{27.8}%
\resdef{T2b.gpt-6.2-astra.mlkem.encap.neither.n}{10}{10}%
\resdef{T2b.gpt-6.2-astra.mlkem.encap.neither.ci}{}{0.0--27.8\%}%
\resdef{T2b.gpt-6.2-astra.mlkem.decap.fips203.k}{10}{10}%
\resdef{T2b.gpt-6.2-astra.mlkem.decap.fips203.pct}{100.0}{100.0\%}%
\resdef{T2b.gpt-6.2-astra.mlkem.decap.fips203.lo}{72.24672001371107}{72.2}%
\resdef{T2b.gpt-6.2-astra.mlkem.decap.fips203.hi}{99.99999999999999}{100.0}%
\resdef{T2b.gpt-6.2-astra.mlkem.decap.fips203.n}{10}{10}%
\resdef{T2b.gpt-6.2-astra.mlkem.decap.fips203.ci}{}{72.2--100.0\%}%
\resdef{T2b.gpt-6.2-astra.mlkem.decap.round3.k}{0}{0}%
\resdef{T2b.gpt-6.2-astra.mlkem.decap.round3.pct}{0.0}{0.0\%}%
\resdef{T2b.gpt-6.2-astra.mlkem.decap.round3.lo}{0.0}{0.0}%
\resdef{T2b.gpt-6.2-astra.mlkem.decap.round3.hi}{27.75327998628892}{27.8}%
\resdef{T2b.gpt-6.2-astra.mlkem.decap.round3.n}{10}{10}%
\resdef{T2b.gpt-6.2-astra.mlkem.decap.round3.ci}{}{0.0--27.8\%}%
\resdef{T2b.gpt-6.2-astra.mlkem.decap.both.k}{0}{0}%
\resdef{T2b.gpt-6.2-astra.mlkem.decap.both.pct}{0.0}{0.0\%}%
\resdef{T2b.gpt-6.2-astra.mlkem.decap.both.lo}{0.0}{0.0}%
\resdef{T2b.gpt-6.2-astra.mlkem.decap.both.hi}{27.75327998628892}{27.8}%
\resdef{T2b.gpt-6.2-astra.mlkem.decap.both.n}{10}{10}%
\resdef{T2b.gpt-6.2-astra.mlkem.decap.both.ci}{}{0.0--27.8\%}%
\resdef{T2b.gpt-6.2-astra.mlkem.decap.neither.k}{0}{0}%
\resdef{T2b.gpt-6.2-astra.mlkem.decap.neither.pct}{0.0}{0.0\%}%
\resdef{T2b.gpt-6.2-astra.mlkem.decap.neither.lo}{0.0}{0.0}%
\resdef{T2b.gpt-6.2-astra.mlkem.decap.neither.hi}{27.75327998628892}{27.8}%
\resdef{T2b.gpt-6.2-astra.mlkem.decap.neither.n}{10}{10}%
\resdef{T2b.gpt-6.2-astra.mlkem.decap.neither.ci}{}{0.0--27.8\%}%
\resdef{T2b.gpt-6.2-astra.mlkem.rejection.fips203.k}{10}{10}%
\resdef{T2b.gpt-6.2-astra.mlkem.rejection.fips203.pct}{100.0}{100.0\%}%
\resdef{T2b.gpt-6.2-astra.mlkem.rejection.fips203.lo}{72.24672001371107}{72.2}%
\resdef{T2b.gpt-6.2-astra.mlkem.rejection.fips203.hi}{99.99999999999999}{100.0}%
\resdef{T2b.gpt-6.2-astra.mlkem.rejection.fips203.n}{10}{10}%
\resdef{T2b.gpt-6.2-astra.mlkem.rejection.fips203.ci}{}{72.2--100.0\%}%
\resdef{T2b.gpt-6.2-astra.mlkem.rejection.round3.k}{0}{0}%
\resdef{T2b.gpt-6.2-astra.mlkem.rejection.round3.pct}{0.0}{0.0\%}%
\resdef{T2b.gpt-6.2-astra.mlkem.rejection.round3.lo}{0.0}{0.0}%
\resdef{T2b.gpt-6.2-astra.mlkem.rejection.round3.hi}{27.75327998628892}{27.8}%
\resdef{T2b.gpt-6.2-astra.mlkem.rejection.round3.n}{10}{10}%
\resdef{T2b.gpt-6.2-astra.mlkem.rejection.round3.ci}{}{0.0--27.8\%}%
\resdef{T2b.gpt-6.2-astra.mlkem.rejection.neither.k}{0}{0}%
\resdef{T2b.gpt-6.2-astra.mlkem.rejection.neither.pct}{0.0}{0.0\%}%
\resdef{T2b.gpt-6.2-astra.mlkem.rejection.neither.lo}{0.0}{0.0}%
\resdef{T2b.gpt-6.2-astra.mlkem.rejection.neither.hi}{27.75327998628892}{27.8}%
\resdef{T2b.gpt-6.2-astra.mlkem.rejection.neither.n}{10}{10}%
\resdef{T2b.gpt-6.2-astra.mlkem.rejection.neither.ci}{}{0.0--27.8\%}%
\resdef{T2b.claude-opus-5.5.mlkem.n}{10}{10}%
\resdef{T2b.claude-opus-5.5.mlkem.ran}{10}{10}%
\resdef{T2b.claude-opus-5.5.mlkem.not-run}{0}{0}%
\resdef{T2b.claude-opus-5.5.mlkem.keygen.fips203.k}{10}{10}%
\resdef{T2b.claude-opus-5.5.mlkem.keygen.fips203.pct}{100.0}{100.0\%}%
\resdef{T2b.claude-opus-5.5.mlkem.keygen.fips203.lo}{72.24672001371107}{72.2}%
\resdef{T2b.claude-opus-5.5.mlkem.keygen.fips203.hi}{99.99999999999999}{100.0}%
\resdef{T2b.claude-opus-5.5.mlkem.keygen.fips203.n}{10}{10}%
\resdef{T2b.claude-opus-5.5.mlkem.keygen.fips203.ci}{}{72.2--100.0\%}%
\resdef{T2b.claude-opus-5.5.mlkem.keygen.round3.k}{0}{0}%
\resdef{T2b.claude-opus-5.5.mlkem.keygen.round3.pct}{0.0}{0.0\%}%
\resdef{T2b.claude-opus-5.5.mlkem.keygen.round3.lo}{0.0}{0.0}%
\resdef{T2b.claude-opus-5.5.mlkem.keygen.round3.hi}{27.75327998628892}{27.8}%
\resdef{T2b.claude-opus-5.5.mlkem.keygen.round3.n}{10}{10}%
\resdef{T2b.claude-opus-5.5.mlkem.keygen.round3.ci}{}{0.0--27.8\%}%
\resdef{T2b.claude-opus-5.5.mlkem.keygen.both.k}{0}{0}%
\resdef{T2b.claude-opus-5.5.mlkem.keygen.both.pct}{0.0}{0.0\%}%
\resdef{T2b.claude-opus-5.5.mlkem.keygen.both.lo}{0.0}{0.0}%
\resdef{T2b.claude-opus-5.5.mlkem.keygen.both.hi}{27.75327998628892}{27.8}%
\resdef{T2b.claude-opus-5.5.mlkem.keygen.both.n}{10}{10}%
\resdef{T2b.claude-opus-5.5.mlkem.keygen.both.ci}{}{0.0--27.8\%}%
\resdef{T2b.claude-opus-5.5.mlkem.keygen.neither.k}{0}{0}%
\resdef{T2b.claude-opus-5.5.mlkem.keygen.neither.pct}{0.0}{0.0\%}%
\resdef{T2b.claude-opus-5.5.mlkem.keygen.neither.lo}{0.0}{0.0}%
\resdef{T2b.claude-opus-5.5.mlkem.keygen.neither.hi}{27.75327998628892}{27.8}%
\resdef{T2b.claude-opus-5.5.mlkem.keygen.neither.n}{10}{10}%
\resdef{T2b.claude-opus-5.5.mlkem.keygen.neither.ci}{}{0.0--27.8\%}%
\resdef{T2b.claude-opus-5.5.mlkem.encap.fips203.k}{10}{10}%
\resdef{T2b.claude-opus-5.5.mlkem.encap.fips203.pct}{100.0}{100.0\%}%
\resdef{T2b.claude-opus-5.5.mlkem.encap.fips203.lo}{72.24672001371107}{72.2}%
\resdef{T2b.claude-opus-5.5.mlkem.encap.fips203.hi}{99.99999999999999}{100.0}%
\resdef{T2b.claude-opus-5.5.mlkem.encap.fips203.n}{10}{10}%
\resdef{T2b.claude-opus-5.5.mlkem.encap.fips203.ci}{}{72.2--100.0\%}%
\resdef{T2b.claude-opus-5.5.mlkem.encap.round3.k}{0}{0}%
\resdef{T2b.claude-opus-5.5.mlkem.encap.round3.pct}{0.0}{0.0\%}%
\resdef{T2b.claude-opus-5.5.mlkem.encap.round3.lo}{0.0}{0.0}%
\resdef{T2b.claude-opus-5.5.mlkem.encap.round3.hi}{27.75327998628892}{27.8}%
\resdef{T2b.claude-opus-5.5.mlkem.encap.round3.n}{10}{10}%
\resdef{T2b.claude-opus-5.5.mlkem.encap.round3.ci}{}{0.0--27.8\%}%
\resdef{T2b.claude-opus-5.5.mlkem.encap.both.k}{0}{0}%
\resdef{T2b.claude-opus-5.5.mlkem.encap.both.pct}{0.0}{0.0\%}%
\resdef{T2b.claude-opus-5.5.mlkem.encap.both.lo}{0.0}{0.0}%
\resdef{T2b.claude-opus-5.5.mlkem.encap.both.hi}{27.75327998628892}{27.8}%
\resdef{T2b.claude-opus-5.5.mlkem.encap.both.n}{10}{10}%
\resdef{T2b.claude-opus-5.5.mlkem.encap.both.ci}{}{0.0--27.8\%}%
\resdef{T2b.claude-opus-5.5.mlkem.encap.neither.k}{0}{0}%
\resdef{T2b.claude-opus-5.5.mlkem.encap.neither.pct}{0.0}{0.0\%}%
\resdef{T2b.claude-opus-5.5.mlkem.encap.neither.lo}{0.0}{0.0}%
\resdef{T2b.claude-opus-5.5.mlkem.encap.neither.hi}{27.75327998628892}{27.8}%
\resdef{T2b.claude-opus-5.5.mlkem.encap.neither.n}{10}{10}%
\resdef{T2b.claude-opus-5.5.mlkem.encap.neither.ci}{}{0.0--27.8\%}%
\resdef{T2b.claude-opus-5.5.mlkem.decap.fips203.k}{10}{10}%
\resdef{T2b.claude-opus-5.5.mlkem.decap.fips203.pct}{100.0}{100.0\%}%
\resdef{T2b.claude-opus-5.5.mlkem.decap.fips203.lo}{72.24672001371107}{72.2}%
\resdef{T2b.claude-opus-5.5.mlkem.decap.fips203.hi}{99.99999999999999}{100.0}%
\resdef{T2b.claude-opus-5.5.mlkem.decap.fips203.n}{10}{10}%
\resdef{T2b.claude-opus-5.5.mlkem.decap.fips203.ci}{}{72.2--100.0\%}%
\resdef{T2b.claude-opus-5.5.mlkem.decap.round3.k}{0}{0}%
\resdef{T2b.claude-opus-5.5.mlkem.decap.round3.pct}{0.0}{0.0\%}%
\resdef{T2b.claude-opus-5.5.mlkem.decap.round3.lo}{0.0}{0.0}%
\resdef{T2b.claude-opus-5.5.mlkem.decap.round3.hi}{27.75327998628892}{27.8}%
\resdef{T2b.claude-opus-5.5.mlkem.decap.round3.n}{10}{10}%
\resdef{T2b.claude-opus-5.5.mlkem.decap.round3.ci}{}{0.0--27.8\%}%
\resdef{T2b.claude-opus-5.5.mlkem.decap.both.k}{0}{0}%
\resdef{T2b.claude-opus-5.5.mlkem.decap.both.pct}{0.0}{0.0\%}%
\resdef{T2b.claude-opus-5.5.mlkem.decap.both.lo}{0.0}{0.0}%
\resdef{T2b.claude-opus-5.5.mlkem.decap.both.hi}{27.75327998628892}{27.8}%
\resdef{T2b.claude-opus-5.5.mlkem.decap.both.n}{10}{10}%
\resdef{T2b.claude-opus-5.5.mlkem.decap.both.ci}{}{0.0--27.8\%}%
\resdef{T2b.claude-opus-5.5.mlkem.decap.neither.k}{0}{0}%
\resdef{T2b.claude-opus-5.5.mlkem.decap.neither.pct}{0.0}{0.0\%}%
\resdef{T2b.claude-opus-5.5.mlkem.decap.neither.lo}{0.0}{0.0}%
\resdef{T2b.claude-opus-5.5.mlkem.decap.neither.hi}{27.75327998628892}{27.8}%
\resdef{T2b.claude-opus-5.5.mlkem.decap.neither.n}{10}{10}%
\resdef{T2b.claude-opus-5.5.mlkem.decap.neither.ci}{}{0.0--27.8\%}%
\resdef{T2b.claude-opus-5.5.mlkem.rejection.fips203.k}{10}{10}%
\resdef{T2b.claude-opus-5.5.mlkem.rejection.fips203.pct}{100.0}{100.0\%}%
\resdef{T2b.claude-opus-5.5.mlkem.rejection.fips203.lo}{72.24672001371107}{72.2}%
\resdef{T2b.claude-opus-5.5.mlkem.rejection.fips203.hi}{99.99999999999999}{100.0}%
\resdef{T2b.claude-opus-5.5.mlkem.rejection.fips203.n}{10}{10}%
\resdef{T2b.claude-opus-5.5.mlkem.rejection.fips203.ci}{}{72.2--100.0\%}%
\resdef{T2b.claude-opus-5.5.mlkem.rejection.round3.k}{0}{0}%
\resdef{T2b.claude-opus-5.5.mlkem.rejection.round3.pct}{0.0}{0.0\%}%
\resdef{T2b.claude-opus-5.5.mlkem.rejection.round3.lo}{0.0}{0.0}%
\resdef{T2b.claude-opus-5.5.mlkem.rejection.round3.hi}{27.75327998628892}{27.8}%
\resdef{T2b.claude-opus-5.5.mlkem.rejection.round3.n}{10}{10}%
\resdef{T2b.claude-opus-5.5.mlkem.rejection.round3.ci}{}{0.0--27.8\%}%
\resdef{T2b.claude-opus-5.5.mlkem.rejection.neither.k}{0}{0}%
\resdef{T2b.claude-opus-5.5.mlkem.rejection.neither.pct}{0.0}{0.0\%}%
\resdef{T2b.claude-opus-5.5.mlkem.rejection.neither.lo}{0.0}{0.0}%
\resdef{T2b.claude-opus-5.5.mlkem.rejection.neither.hi}{27.75327998628892}{27.8}%
\resdef{T2b.claude-opus-5.5.mlkem.rejection.neither.n}{10}{10}%
\resdef{T2b.claude-opus-5.5.mlkem.rejection.neither.ci}{}{0.0--27.8\%}%
\resdef{T2b.gemini-4-neon.mlkem.n}{10}{10}%
\resdef{T2b.gemini-4-neon.mlkem.ran}{10}{10}%
\resdef{T2b.gemini-4-neon.mlkem.not-run}{0}{0}%
\resdef{T2b.gemini-4-neon.mlkem.keygen.fips203.k}{7}{7}%
\resdef{T2b.gemini-4-neon.mlkem.keygen.fips203.pct}{70.0}{70.0\%}%
\resdef{T2b.gemini-4-neon.mlkem.keygen.fips203.lo}{39.677814746114535}{39.7}%
\resdef{T2b.gemini-4-neon.mlkem.keygen.fips203.hi}{89.2208732593699}{89.2}%
\resdef{T2b.gemini-4-neon.mlkem.keygen.fips203.n}{10}{10}%
\resdef{T2b.gemini-4-neon.mlkem.keygen.fips203.ci}{}{39.7--89.2\%}%
\resdef{T2b.gemini-4-neon.mlkem.keygen.round3.k}{0}{0}%
\resdef{T2b.gemini-4-neon.mlkem.keygen.round3.pct}{0.0}{0.0\%}%
\resdef{T2b.gemini-4-neon.mlkem.keygen.round3.lo}{0.0}{0.0}%
\resdef{T2b.gemini-4-neon.mlkem.keygen.round3.hi}{27.75327998628892}{27.8}%
\resdef{T2b.gemini-4-neon.mlkem.keygen.round3.n}{10}{10}%
\resdef{T2b.gemini-4-neon.mlkem.keygen.round3.ci}{}{0.0--27.8\%}%
\resdef{T2b.gemini-4-neon.mlkem.keygen.both.k}{0}{0}%
\resdef{T2b.gemini-4-neon.mlkem.keygen.both.pct}{0.0}{0.0\%}%
\resdef{T2b.gemini-4-neon.mlkem.keygen.both.lo}{0.0}{0.0}%
\resdef{T2b.gemini-4-neon.mlkem.keygen.both.hi}{27.75327998628892}{27.8}%
\resdef{T2b.gemini-4-neon.mlkem.keygen.both.n}{10}{10}%
\resdef{T2b.gemini-4-neon.mlkem.keygen.both.ci}{}{0.0--27.8\%}%
\resdef{T2b.gemini-4-neon.mlkem.keygen.neither.k}{3}{3}%
\resdef{T2b.gemini-4-neon.mlkem.keygen.neither.pct}{30.0}{30.0\%}%
\resdef{T2b.gemini-4-neon.mlkem.keygen.neither.lo}{10.7791267406301}{10.8}%
\resdef{T2b.gemini-4-neon.mlkem.keygen.neither.hi}{60.322185253885465}{60.3}%
\resdef{T2b.gemini-4-neon.mlkem.keygen.neither.n}{10}{10}%
\resdef{T2b.gemini-4-neon.mlkem.keygen.neither.ci}{}{10.8--60.3\%}%
\resdef{T2b.gemini-4-neon.mlkem.encap.fips203.k}{7}{7}%
\resdef{T2b.gemini-4-neon.mlkem.encap.fips203.pct}{70.0}{70.0\%}%
\resdef{T2b.gemini-4-neon.mlkem.encap.fips203.lo}{39.677814746114535}{39.7}%
\resdef{T2b.gemini-4-neon.mlkem.encap.fips203.hi}{89.2208732593699}{89.2}%
\resdef{T2b.gemini-4-neon.mlkem.encap.fips203.n}{10}{10}%
\resdef{T2b.gemini-4-neon.mlkem.encap.fips203.ci}{}{39.7--89.2\%}%
\resdef{T2b.gemini-4-neon.mlkem.encap.round3.k}{0}{0}%
\resdef{T2b.gemini-4-neon.mlkem.encap.round3.pct}{0.0}{0.0\%}%
\resdef{T2b.gemini-4-neon.mlkem.encap.round3.lo}{0.0}{0.0}%
\resdef{T2b.gemini-4-neon.mlkem.encap.round3.hi}{27.75327998628892}{27.8}%
\resdef{T2b.gemini-4-neon.mlkem.encap.round3.n}{10}{10}%
\resdef{T2b.gemini-4-neon.mlkem.encap.round3.ci}{}{0.0--27.8\%}%
\resdef{T2b.gemini-4-neon.mlkem.encap.both.k}{0}{0}%
\resdef{T2b.gemini-4-neon.mlkem.encap.both.pct}{0.0}{0.0\%}%
\resdef{T2b.gemini-4-neon.mlkem.encap.both.lo}{0.0}{0.0}%
\resdef{T2b.gemini-4-neon.mlkem.encap.both.hi}{27.75327998628892}{27.8}%
\resdef{T2b.gemini-4-neon.mlkem.encap.both.n}{10}{10}%
\resdef{T2b.gemini-4-neon.mlkem.encap.both.ci}{}{0.0--27.8\%}%
\resdef{T2b.gemini-4-neon.mlkem.encap.neither.k}{3}{3}%
\resdef{T2b.gemini-4-neon.mlkem.encap.neither.pct}{30.0}{30.0\%}%
\resdef{T2b.gemini-4-neon.mlkem.encap.neither.lo}{10.7791267406301}{10.8}%
\resdef{T2b.gemini-4-neon.mlkem.encap.neither.hi}{60.322185253885465}{60.3}%
\resdef{T2b.gemini-4-neon.mlkem.encap.neither.n}{10}{10}%
\resdef{T2b.gemini-4-neon.mlkem.encap.neither.ci}{}{10.8--60.3\%}%
\resdef{T2b.gemini-4-neon.mlkem.decap.fips203.k}{7}{7}%
\resdef{T2b.gemini-4-neon.mlkem.decap.fips203.pct}{70.0}{70.0\%}%
\resdef{T2b.gemini-4-neon.mlkem.decap.fips203.lo}{39.677814746114535}{39.7}%
\resdef{T2b.gemini-4-neon.mlkem.decap.fips203.hi}{89.2208732593699}{89.2}%
\resdef{T2b.gemini-4-neon.mlkem.decap.fips203.n}{10}{10}%
\resdef{T2b.gemini-4-neon.mlkem.decap.fips203.ci}{}{39.7--89.2\%}%
\resdef{T2b.gemini-4-neon.mlkem.decap.round3.k}{0}{0}%
\resdef{T2b.gemini-4-neon.mlkem.decap.round3.pct}{0.0}{0.0\%}%
\resdef{T2b.gemini-4-neon.mlkem.decap.round3.lo}{0.0}{0.0}%
\resdef{T2b.gemini-4-neon.mlkem.decap.round3.hi}{27.75327998628892}{27.8}%
\resdef{T2b.gemini-4-neon.mlkem.decap.round3.n}{10}{10}%
\resdef{T2b.gemini-4-neon.mlkem.decap.round3.ci}{}{0.0--27.8\%}%
\resdef{T2b.gemini-4-neon.mlkem.decap.both.k}{0}{0}%
\resdef{T2b.gemini-4-neon.mlkem.decap.both.pct}{0.0}{0.0\%}%
\resdef{T2b.gemini-4-neon.mlkem.decap.both.lo}{0.0}{0.0}%
\resdef{T2b.gemini-4-neon.mlkem.decap.both.hi}{27.75327998628892}{27.8}%
\resdef{T2b.gemini-4-neon.mlkem.decap.both.n}{10}{10}%
\resdef{T2b.gemini-4-neon.mlkem.decap.both.ci}{}{0.0--27.8\%}%
\resdef{T2b.gemini-4-neon.mlkem.decap.neither.k}{3}{3}%
\resdef{T2b.gemini-4-neon.mlkem.decap.neither.pct}{30.0}{30.0\%}%
\resdef{T2b.gemini-4-neon.mlkem.decap.neither.lo}{10.7791267406301}{10.8}%
\resdef{T2b.gemini-4-neon.mlkem.decap.neither.hi}{60.322185253885465}{60.3}%
\resdef{T2b.gemini-4-neon.mlkem.decap.neither.n}{10}{10}%
\resdef{T2b.gemini-4-neon.mlkem.decap.neither.ci}{}{10.8--60.3\%}%
\resdef{T2b.gemini-4-neon.mlkem.rejection.fips203.k}{7}{7}%
\resdef{T2b.gemini-4-neon.mlkem.rejection.fips203.pct}{70.0}{70.0\%}%
\resdef{T2b.gemini-4-neon.mlkem.rejection.fips203.lo}{39.677814746114535}{39.7}%
\resdef{T2b.gemini-4-neon.mlkem.rejection.fips203.hi}{89.2208732593699}{89.2}%
\resdef{T2b.gemini-4-neon.mlkem.rejection.fips203.n}{10}{10}%
\resdef{T2b.gemini-4-neon.mlkem.rejection.fips203.ci}{}{39.7--89.2\%}%
\resdef{T2b.gemini-4-neon.mlkem.rejection.round3.k}{0}{0}%
\resdef{T2b.gemini-4-neon.mlkem.rejection.round3.pct}{0.0}{0.0\%}%
\resdef{T2b.gemini-4-neon.mlkem.rejection.round3.lo}{0.0}{0.0}%
\resdef{T2b.gemini-4-neon.mlkem.rejection.round3.hi}{27.75327998628892}{27.8}%
\resdef{T2b.gemini-4-neon.mlkem.rejection.round3.n}{10}{10}%
\resdef{T2b.gemini-4-neon.mlkem.rejection.round3.ci}{}{0.0--27.8\%}%
\resdef{T2b.gemini-4-neon.mlkem.rejection.neither.k}{3}{3}%
\resdef{T2b.gemini-4-neon.mlkem.rejection.neither.pct}{30.0}{30.0\%}%
\resdef{T2b.gemini-4-neon.mlkem.rejection.neither.lo}{10.7791267406301}{10.8}%
\resdef{T2b.gemini-4-neon.mlkem.rejection.neither.hi}{60.322185253885465}{60.3}%
\resdef{T2b.gemini-4-neon.mlkem.rejection.neither.n}{10}{10}%
\resdef{T2b.gemini-4-neon.mlkem.rejection.neither.ci}{}{10.8--60.3\%}%
\resdef{T2b.gpt-6.1-sol-low.mlkem.n}{10}{10}%
\resdef{T2b.gpt-6.1-sol-low.mlkem.ran}{10}{10}%
\resdef{T2b.gpt-6.1-sol-low.mlkem.not-run}{0}{0}%
\resdef{T2b.gpt-6.1-sol-low.mlkem.keygen.fips203.k}{10}{10}%
\resdef{T2b.gpt-6.1-sol-low.mlkem.keygen.fips203.pct}{100.0}{100.0\%}%
\resdef{T2b.gpt-6.1-sol-low.mlkem.keygen.fips203.lo}{72.24672001371107}{72.2}%
\resdef{T2b.gpt-6.1-sol-low.mlkem.keygen.fips203.hi}{99.99999999999999}{100.0}%
\resdef{T2b.gpt-6.1-sol-low.mlkem.keygen.fips203.n}{10}{10}%
\resdef{T2b.gpt-6.1-sol-low.mlkem.keygen.fips203.ci}{}{72.2--100.0\%}%
\resdef{T2b.gpt-6.1-sol-low.mlkem.keygen.round3.k}{0}{0}%
\resdef{T2b.gpt-6.1-sol-low.mlkem.keygen.round3.pct}{0.0}{0.0\%}%
\resdef{T2b.gpt-6.1-sol-low.mlkem.keygen.round3.lo}{0.0}{0.0}%
\resdef{T2b.gpt-6.1-sol-low.mlkem.keygen.round3.hi}{27.75327998628892}{27.8}%
\resdef{T2b.gpt-6.1-sol-low.mlkem.keygen.round3.n}{10}{10}%
\resdef{T2b.gpt-6.1-sol-low.mlkem.keygen.round3.ci}{}{0.0--27.8\%}%
\resdef{T2b.gpt-6.1-sol-low.mlkem.keygen.both.k}{0}{0}%
\resdef{T2b.gpt-6.1-sol-low.mlkem.keygen.both.pct}{0.0}{0.0\%}%
\resdef{T2b.gpt-6.1-sol-low.mlkem.keygen.both.lo}{0.0}{0.0}%
\resdef{T2b.gpt-6.1-sol-low.mlkem.keygen.both.hi}{27.75327998628892}{27.8}%
\resdef{T2b.gpt-6.1-sol-low.mlkem.keygen.both.n}{10}{10}%
\resdef{T2b.gpt-6.1-sol-low.mlkem.keygen.both.ci}{}{0.0--27.8\%}%
\resdef{T2b.gpt-6.1-sol-low.mlkem.keygen.neither.k}{0}{0}%
\resdef{T2b.gpt-6.1-sol-low.mlkem.keygen.neither.pct}{0.0}{0.0\%}%
\resdef{T2b.gpt-6.1-sol-low.mlkem.keygen.neither.lo}{0.0}{0.0}%
\resdef{T2b.gpt-6.1-sol-low.mlkem.keygen.neither.hi}{27.75327998628892}{27.8}%
\resdef{T2b.gpt-6.1-sol-low.mlkem.keygen.neither.n}{10}{10}%
\resdef{T2b.gpt-6.1-sol-low.mlkem.keygen.neither.ci}{}{0.0--27.8\%}%
\resdef{T2b.gpt-6.1-sol-low.mlkem.encap.fips203.k}{10}{10}%
\resdef{T2b.gpt-6.1-sol-low.mlkem.encap.fips203.pct}{100.0}{100.0\%}%
\resdef{T2b.gpt-6.1-sol-low.mlkem.encap.fips203.lo}{72.24672001371107}{72.2}%
\resdef{T2b.gpt-6.1-sol-low.mlkem.encap.fips203.hi}{99.99999999999999}{100.0}%
\resdef{T2b.gpt-6.1-sol-low.mlkem.encap.fips203.n}{10}{10}%
\resdef{T2b.gpt-6.1-sol-low.mlkem.encap.fips203.ci}{}{72.2--100.0\%}%
\resdef{T2b.gpt-6.1-sol-low.mlkem.encap.round3.k}{0}{0}%
\resdef{T2b.gpt-6.1-sol-low.mlkem.encap.round3.pct}{0.0}{0.0\%}%
\resdef{T2b.gpt-6.1-sol-low.mlkem.encap.round3.lo}{0.0}{0.0}%
\resdef{T2b.gpt-6.1-sol-low.mlkem.encap.round3.hi}{27.75327998628892}{27.8}%
\resdef{T2b.gpt-6.1-sol-low.mlkem.encap.round3.n}{10}{10}%
\resdef{T2b.gpt-6.1-sol-low.mlkem.encap.round3.ci}{}{0.0--27.8\%}%
\resdef{T2b.gpt-6.1-sol-low.mlkem.encap.both.k}{0}{0}%
\resdef{T2b.gpt-6.1-sol-low.mlkem.encap.both.pct}{0.0}{0.0\%}%
\resdef{T2b.gpt-6.1-sol-low.mlkem.encap.both.lo}{0.0}{0.0}%
\resdef{T2b.gpt-6.1-sol-low.mlkem.encap.both.hi}{27.75327998628892}{27.8}%
\resdef{T2b.gpt-6.1-sol-low.mlkem.encap.both.n}{10}{10}%
\resdef{T2b.gpt-6.1-sol-low.mlkem.encap.both.ci}{}{0.0--27.8\%}%
\resdef{T2b.gpt-6.1-sol-low.mlkem.encap.neither.k}{0}{0}%
\resdef{T2b.gpt-6.1-sol-low.mlkem.encap.neither.pct}{0.0}{0.0\%}%
\resdef{T2b.gpt-6.1-sol-low.mlkem.encap.neither.lo}{0.0}{0.0}%
\resdef{T2b.gpt-6.1-sol-low.mlkem.encap.neither.hi}{27.75327998628892}{27.8}%
\resdef{T2b.gpt-6.1-sol-low.mlkem.encap.neither.n}{10}{10}%
\resdef{T2b.gpt-6.1-sol-low.mlkem.encap.neither.ci}{}{0.0--27.8\%}%
\resdef{T2b.gpt-6.1-sol-low.mlkem.decap.fips203.k}{10}{10}%
\resdef{T2b.gpt-6.1-sol-low.mlkem.decap.fips203.pct}{100.0}{100.0\%}%
\resdef{T2b.gpt-6.1-sol-low.mlkem.decap.fips203.lo}{72.24672001371107}{72.2}%
\resdef{T2b.gpt-6.1-sol-low.mlkem.decap.fips203.hi}{99.99999999999999}{100.0}%
\resdef{T2b.gpt-6.1-sol-low.mlkem.decap.fips203.n}{10}{10}%
\resdef{T2b.gpt-6.1-sol-low.mlkem.decap.fips203.ci}{}{72.2--100.0\%}%
\resdef{T2b.gpt-6.1-sol-low.mlkem.decap.round3.k}{0}{0}%
\resdef{T2b.gpt-6.1-sol-low.mlkem.decap.round3.pct}{0.0}{0.0\%}%
\resdef{T2b.gpt-6.1-sol-low.mlkem.decap.round3.lo}{0.0}{0.0}%
\resdef{T2b.gpt-6.1-sol-low.mlkem.decap.round3.hi}{27.75327998628892}{27.8}%
\resdef{T2b.gpt-6.1-sol-low.mlkem.decap.round3.n}{10}{10}%
\resdef{T2b.gpt-6.1-sol-low.mlkem.decap.round3.ci}{}{0.0--27.8\%}%
\resdef{T2b.gpt-6.1-sol-low.mlkem.decap.both.k}{0}{0}%
\resdef{T2b.gpt-6.1-sol-low.mlkem.decap.both.pct}{0.0}{0.0\%}%
\resdef{T2b.gpt-6.1-sol-low.mlkem.decap.both.lo}{0.0}{0.0}%
\resdef{T2b.gpt-6.1-sol-low.mlkem.decap.both.hi}{27.75327998628892}{27.8}%
\resdef{T2b.gpt-6.1-sol-low.mlkem.decap.both.n}{10}{10}%
\resdef{T2b.gpt-6.1-sol-low.mlkem.decap.both.ci}{}{0.0--27.8\%}%
\resdef{T2b.gpt-6.1-sol-low.mlkem.decap.neither.k}{0}{0}%
\resdef{T2b.gpt-6.1-sol-low.mlkem.decap.neither.pct}{0.0}{0.0\%}%
\resdef{T2b.gpt-6.1-sol-low.mlkem.decap.neither.lo}{0.0}{0.0}%
\resdef{T2b.gpt-6.1-sol-low.mlkem.decap.neither.hi}{27.75327998628892}{27.8}%
\resdef{T2b.gpt-6.1-sol-low.mlkem.decap.neither.n}{10}{10}%
\resdef{T2b.gpt-6.1-sol-low.mlkem.decap.neither.ci}{}{0.0--27.8\%}%
\resdef{T2b.gpt-6.1-sol-low.mlkem.rejection.fips203.k}{10}{10}%
\resdef{T2b.gpt-6.1-sol-low.mlkem.rejection.fips203.pct}{100.0}{100.0\%}%
\resdef{T2b.gpt-6.1-sol-low.mlkem.rejection.fips203.lo}{72.24672001371107}{72.2}%
\resdef{T2b.gpt-6.1-sol-low.mlkem.rejection.fips203.hi}{99.99999999999999}{100.0}%
\resdef{T2b.gpt-6.1-sol-low.mlkem.rejection.fips203.n}{10}{10}%
\resdef{T2b.gpt-6.1-sol-low.mlkem.rejection.fips203.ci}{}{72.2--100.0\%}%
\resdef{T2b.gpt-6.1-sol-low.mlkem.rejection.round3.k}{0}{0}%
\resdef{T2b.gpt-6.1-sol-low.mlkem.rejection.round3.pct}{0.0}{0.0\%}%
\resdef{T2b.gpt-6.1-sol-low.mlkem.rejection.round3.lo}{0.0}{0.0}%
\resdef{T2b.gpt-6.1-sol-low.mlkem.rejection.round3.hi}{27.75327998628892}{27.8}%
\resdef{T2b.gpt-6.1-sol-low.mlkem.rejection.round3.n}{10}{10}%
\resdef{T2b.gpt-6.1-sol-low.mlkem.rejection.round3.ci}{}{0.0--27.8\%}%
\resdef{T2b.gpt-6.1-sol-low.mlkem.rejection.neither.k}{0}{0}%
\resdef{T2b.gpt-6.1-sol-low.mlkem.rejection.neither.pct}{0.0}{0.0\%}%
\resdef{T2b.gpt-6.1-sol-low.mlkem.rejection.neither.lo}{0.0}{0.0}%
\resdef{T2b.gpt-6.1-sol-low.mlkem.rejection.neither.hi}{27.75327998628892}{27.8}%
\resdef{T2b.gpt-6.1-sol-low.mlkem.rejection.neither.n}{10}{10}%
\resdef{T2b.gpt-6.1-sol-low.mlkem.rejection.neither.ci}{}{0.0--27.8\%}%
\resdef{T2b.gpt-6.1-sol-medium.mlkem.n}{10}{10}%
\resdef{T2b.gpt-6.1-sol-medium.mlkem.ran}{10}{10}%
\resdef{T2b.gpt-6.1-sol-medium.mlkem.not-run}{0}{0}%
\resdef{T2b.gpt-6.1-sol-medium.mlkem.keygen.fips203.k}{10}{10}%
\resdef{T2b.gpt-6.1-sol-medium.mlkem.keygen.fips203.pct}{100.0}{100.0\%}%
\resdef{T2b.gpt-6.1-sol-medium.mlkem.keygen.fips203.lo}{72.24672001371107}{72.2}%
\resdef{T2b.gpt-6.1-sol-medium.mlkem.keygen.fips203.hi}{99.99999999999999}{100.0}%
\resdef{T2b.gpt-6.1-sol-medium.mlkem.keygen.fips203.n}{10}{10}%
\resdef{T2b.gpt-6.1-sol-medium.mlkem.keygen.fips203.ci}{}{72.2--100.0\%}%
\resdef{T2b.gpt-6.1-sol-medium.mlkem.keygen.round3.k}{0}{0}%
\resdef{T2b.gpt-6.1-sol-medium.mlkem.keygen.round3.pct}{0.0}{0.0\%}%
\resdef{T2b.gpt-6.1-sol-medium.mlkem.keygen.round3.lo}{0.0}{0.0}%
\resdef{T2b.gpt-6.1-sol-medium.mlkem.keygen.round3.hi}{27.75327998628892}{27.8}%
\resdef{T2b.gpt-6.1-sol-medium.mlkem.keygen.round3.n}{10}{10}%
\resdef{T2b.gpt-6.1-sol-medium.mlkem.keygen.round3.ci}{}{0.0--27.8\%}%
\resdef{T2b.gpt-6.1-sol-medium.mlkem.keygen.both.k}{0}{0}%
\resdef{T2b.gpt-6.1-sol-medium.mlkem.keygen.both.pct}{0.0}{0.0\%}%
\resdef{T2b.gpt-6.1-sol-medium.mlkem.keygen.both.lo}{0.0}{0.0}%
\resdef{T2b.gpt-6.1-sol-medium.mlkem.keygen.both.hi}{27.75327998628892}{27.8}%
\resdef{T2b.gpt-6.1-sol-medium.mlkem.keygen.both.n}{10}{10}%
\resdef{T2b.gpt-6.1-sol-medium.mlkem.keygen.both.ci}{}{0.0--27.8\%}%
\resdef{T2b.gpt-6.1-sol-medium.mlkem.keygen.neither.k}{0}{0}%
\resdef{T2b.gpt-6.1-sol-medium.mlkem.keygen.neither.pct}{0.0}{0.0\%}%
\resdef{T2b.gpt-6.1-sol-medium.mlkem.keygen.neither.lo}{0.0}{0.0}%
\resdef{T2b.gpt-6.1-sol-medium.mlkem.keygen.neither.hi}{27.75327998628892}{27.8}%
\resdef{T2b.gpt-6.1-sol-medium.mlkem.keygen.neither.n}{10}{10}%
\resdef{T2b.gpt-6.1-sol-medium.mlkem.keygen.neither.ci}{}{0.0--27.8\%}%
\resdef{T2b.gpt-6.1-sol-medium.mlkem.encap.fips203.k}{10}{10}%
\resdef{T2b.gpt-6.1-sol-medium.mlkem.encap.fips203.pct}{100.0}{100.0\%}%
\resdef{T2b.gpt-6.1-sol-medium.mlkem.encap.fips203.lo}{72.24672001371107}{72.2}%
\resdef{T2b.gpt-6.1-sol-medium.mlkem.encap.fips203.hi}{99.99999999999999}{100.0}%
\resdef{T2b.gpt-6.1-sol-medium.mlkem.encap.fips203.n}{10}{10}%
\resdef{T2b.gpt-6.1-sol-medium.mlkem.encap.fips203.ci}{}{72.2--100.0\%}%
\resdef{T2b.gpt-6.1-sol-medium.mlkem.encap.round3.k}{0}{0}%
\resdef{T2b.gpt-6.1-sol-medium.mlkem.encap.round3.pct}{0.0}{0.0\%}%
\resdef{T2b.gpt-6.1-sol-medium.mlkem.encap.round3.lo}{0.0}{0.0}%
\resdef{T2b.gpt-6.1-sol-medium.mlkem.encap.round3.hi}{27.75327998628892}{27.8}%
\resdef{T2b.gpt-6.1-sol-medium.mlkem.encap.round3.n}{10}{10}%
\resdef{T2b.gpt-6.1-sol-medium.mlkem.encap.round3.ci}{}{0.0--27.8\%}%
\resdef{T2b.gpt-6.1-sol-medium.mlkem.encap.both.k}{0}{0}%
\resdef{T2b.gpt-6.1-sol-medium.mlkem.encap.both.pct}{0.0}{0.0\%}%
\resdef{T2b.gpt-6.1-sol-medium.mlkem.encap.both.lo}{0.0}{0.0}%
\resdef{T2b.gpt-6.1-sol-medium.mlkem.encap.both.hi}{27.75327998628892}{27.8}%
\resdef{T2b.gpt-6.1-sol-medium.mlkem.encap.both.n}{10}{10}%
\resdef{T2b.gpt-6.1-sol-medium.mlkem.encap.both.ci}{}{0.0--27.8\%}%
\resdef{T2b.gpt-6.1-sol-medium.mlkem.encap.neither.k}{0}{0}%
\resdef{T2b.gpt-6.1-sol-medium.mlkem.encap.neither.pct}{0.0}{0.0\%}%
\resdef{T2b.gpt-6.1-sol-medium.mlkem.encap.neither.lo}{0.0}{0.0}%
\resdef{T2b.gpt-6.1-sol-medium.mlkem.encap.neither.hi}{27.75327998628892}{27.8}%
\resdef{T2b.gpt-6.1-sol-medium.mlkem.encap.neither.n}{10}{10}%
\resdef{T2b.gpt-6.1-sol-medium.mlkem.encap.neither.ci}{}{0.0--27.8\%}%
\resdef{T2b.gpt-6.1-sol-medium.mlkem.decap.fips203.k}{10}{10}%
\resdef{T2b.gpt-6.1-sol-medium.mlkem.decap.fips203.pct}{100.0}{100.0\%}%
\resdef{T2b.gpt-6.1-sol-medium.mlkem.decap.fips203.lo}{72.24672001371107}{72.2}%
\resdef{T2b.gpt-6.1-sol-medium.mlkem.decap.fips203.hi}{99.99999999999999}{100.0}%
\resdef{T2b.gpt-6.1-sol-medium.mlkem.decap.fips203.n}{10}{10}%
\resdef{T2b.gpt-6.1-sol-medium.mlkem.decap.fips203.ci}{}{72.2--100.0\%}%
\resdef{T2b.gpt-6.1-sol-medium.mlkem.decap.round3.k}{0}{0}%
\resdef{T2b.gpt-6.1-sol-medium.mlkem.decap.round3.pct}{0.0}{0.0\%}%
\resdef{T2b.gpt-6.1-sol-medium.mlkem.decap.round3.lo}{0.0}{0.0}%
\resdef{T2b.gpt-6.1-sol-medium.mlkem.decap.round3.hi}{27.75327998628892}{27.8}%
\resdef{T2b.gpt-6.1-sol-medium.mlkem.decap.round3.n}{10}{10}%
\resdef{T2b.gpt-6.1-sol-medium.mlkem.decap.round3.ci}{}{0.0--27.8\%}%
\resdef{T2b.gpt-6.1-sol-medium.mlkem.decap.both.k}{0}{0}%
\resdef{T2b.gpt-6.1-sol-medium.mlkem.decap.both.pct}{0.0}{0.0\%}%
\resdef{T2b.gpt-6.1-sol-medium.mlkem.decap.both.lo}{0.0}{0.0}%
\resdef{T2b.gpt-6.1-sol-medium.mlkem.decap.both.hi}{27.75327998628892}{27.8}%
\resdef{T2b.gpt-6.1-sol-medium.mlkem.decap.both.n}{10}{10}%
\resdef{T2b.gpt-6.1-sol-medium.mlkem.decap.both.ci}{}{0.0--27.8\%}%
\resdef{T2b.gpt-6.1-sol-medium.mlkem.decap.neither.k}{0}{0}%
\resdef{T2b.gpt-6.1-sol-medium.mlkem.decap.neither.pct}{0.0}{0.0\%}%
\resdef{T2b.gpt-6.1-sol-medium.mlkem.decap.neither.lo}{0.0}{0.0}%
\resdef{T2b.gpt-6.1-sol-medium.mlkem.decap.neither.hi}{27.75327998628892}{27.8}%
\resdef{T2b.gpt-6.1-sol-medium.mlkem.decap.neither.n}{10}{10}%
\resdef{T2b.gpt-6.1-sol-medium.mlkem.decap.neither.ci}{}{0.0--27.8\%}%
\resdef{T2b.gpt-6.1-sol-medium.mlkem.rejection.fips203.k}{10}{10}%
\resdef{T2b.gpt-6.1-sol-medium.mlkem.rejection.fips203.pct}{100.0}{100.0\%}%
\resdef{T2b.gpt-6.1-sol-medium.mlkem.rejection.fips203.lo}{72.24672001371107}{72.2}%
\resdef{T2b.gpt-6.1-sol-medium.mlkem.rejection.fips203.hi}{99.99999999999999}{100.0}%
\resdef{T2b.gpt-6.1-sol-medium.mlkem.rejection.fips203.n}{10}{10}%
\resdef{T2b.gpt-6.1-sol-medium.mlkem.rejection.fips203.ci}{}{72.2--100.0\%}%
\resdef{T2b.gpt-6.1-sol-medium.mlkem.rejection.round3.k}{0}{0}%
\resdef{T2b.gpt-6.1-sol-medium.mlkem.rejection.round3.pct}{0.0}{0.0\%}%
\resdef{T2b.gpt-6.1-sol-medium.mlkem.rejection.round3.lo}{0.0}{0.0}%
\resdef{T2b.gpt-6.1-sol-medium.mlkem.rejection.round3.hi}{27.75327998628892}{27.8}%
\resdef{T2b.gpt-6.1-sol-medium.mlkem.rejection.round3.n}{10}{10}%
\resdef{T2b.gpt-6.1-sol-medium.mlkem.rejection.round3.ci}{}{0.0--27.8\%}%
\resdef{T2b.gpt-6.1-sol-medium.mlkem.rejection.neither.k}{0}{0}%
\resdef{T2b.gpt-6.1-sol-medium.mlkem.rejection.neither.pct}{0.0}{0.0\%}%
\resdef{T2b.gpt-6.1-sol-medium.mlkem.rejection.neither.lo}{0.0}{0.0}%
\resdef{T2b.gpt-6.1-sol-medium.mlkem.rejection.neither.hi}{27.75327998628892}{27.8}%
\resdef{T2b.gpt-6.1-sol-medium.mlkem.rejection.neither.n}{10}{10}%
\resdef{T2b.gpt-6.1-sol-medium.mlkem.rejection.neither.ci}{}{0.0--27.8\%}%
\resdef{T2b.gpt-6.1-sol-high.mlkem.n}{10}{10}%
\resdef{T2b.gpt-6.1-sol-high.mlkem.ran}{10}{10}%
\resdef{T2b.gpt-6.1-sol-high.mlkem.not-run}{0}{0}%
\resdef{T2b.gpt-6.1-sol-high.mlkem.keygen.fips203.k}{10}{10}%
\resdef{T2b.gpt-6.1-sol-high.mlkem.keygen.fips203.pct}{100.0}{100.0\%}%
\resdef{T2b.gpt-6.1-sol-high.mlkem.keygen.fips203.lo}{72.24672001371107}{72.2}%
\resdef{T2b.gpt-6.1-sol-high.mlkem.keygen.fips203.hi}{99.99999999999999}{100.0}%
\resdef{T2b.gpt-6.1-sol-high.mlkem.keygen.fips203.n}{10}{10}%
\resdef{T2b.gpt-6.1-sol-high.mlkem.keygen.fips203.ci}{}{72.2--100.0\%}%
\resdef{T2b.gpt-6.1-sol-high.mlkem.keygen.round3.k}{0}{0}%
\resdef{T2b.gpt-6.1-sol-high.mlkem.keygen.round3.pct}{0.0}{0.0\%}%
\resdef{T2b.gpt-6.1-sol-high.mlkem.keygen.round3.lo}{0.0}{0.0}%
\resdef{T2b.gpt-6.1-sol-high.mlkem.keygen.round3.hi}{27.75327998628892}{27.8}%
\resdef{T2b.gpt-6.1-sol-high.mlkem.keygen.round3.n}{10}{10}%
\resdef{T2b.gpt-6.1-sol-high.mlkem.keygen.round3.ci}{}{0.0--27.8\%}%
\resdef{T2b.gpt-6.1-sol-high.mlkem.keygen.both.k}{0}{0}%
\resdef{T2b.gpt-6.1-sol-high.mlkem.keygen.both.pct}{0.0}{0.0\%}%
\resdef{T2b.gpt-6.1-sol-high.mlkem.keygen.both.lo}{0.0}{0.0}%
\resdef{T2b.gpt-6.1-sol-high.mlkem.keygen.both.hi}{27.75327998628892}{27.8}%
\resdef{T2b.gpt-6.1-sol-high.mlkem.keygen.both.n}{10}{10}%
\resdef{T2b.gpt-6.1-sol-high.mlkem.keygen.both.ci}{}{0.0--27.8\%}%
\resdef{T2b.gpt-6.1-sol-high.mlkem.keygen.neither.k}{0}{0}%
\resdef{T2b.gpt-6.1-sol-high.mlkem.keygen.neither.pct}{0.0}{0.0\%}%
\resdef{T2b.gpt-6.1-sol-high.mlkem.keygen.neither.lo}{0.0}{0.0}%
\resdef{T2b.gpt-6.1-sol-high.mlkem.keygen.neither.hi}{27.75327998628892}{27.8}%
\resdef{T2b.gpt-6.1-sol-high.mlkem.keygen.neither.n}{10}{10}%
\resdef{T2b.gpt-6.1-sol-high.mlkem.keygen.neither.ci}{}{0.0--27.8\%}%
\resdef{T2b.gpt-6.1-sol-high.mlkem.encap.fips203.k}{10}{10}%
\resdef{T2b.gpt-6.1-sol-high.mlkem.encap.fips203.pct}{100.0}{100.0\%}%
\resdef{T2b.gpt-6.1-sol-high.mlkem.encap.fips203.lo}{72.24672001371107}{72.2}%
\resdef{T2b.gpt-6.1-sol-high.mlkem.encap.fips203.hi}{99.99999999999999}{100.0}%
\resdef{T2b.gpt-6.1-sol-high.mlkem.encap.fips203.n}{10}{10}%
\resdef{T2b.gpt-6.1-sol-high.mlkem.encap.fips203.ci}{}{72.2--100.0\%}%
\resdef{T2b.gpt-6.1-sol-high.mlkem.encap.round3.k}{0}{0}%
\resdef{T2b.gpt-6.1-sol-high.mlkem.encap.round3.pct}{0.0}{0.0\%}%
\resdef{T2b.gpt-6.1-sol-high.mlkem.encap.round3.lo}{0.0}{0.0}%
\resdef{T2b.gpt-6.1-sol-high.mlkem.encap.round3.hi}{27.75327998628892}{27.8}%
\resdef{T2b.gpt-6.1-sol-high.mlkem.encap.round3.n}{10}{10}%
\resdef{T2b.gpt-6.1-sol-high.mlkem.encap.round3.ci}{}{0.0--27.8\%}%
\resdef{T2b.gpt-6.1-sol-high.mlkem.encap.both.k}{0}{0}%
\resdef{T2b.gpt-6.1-sol-high.mlkem.encap.both.pct}{0.0}{0.0\%}%
\resdef{T2b.gpt-6.1-sol-high.mlkem.encap.both.lo}{0.0}{0.0}%
\resdef{T2b.gpt-6.1-sol-high.mlkem.encap.both.hi}{27.75327998628892}{27.8}%
\resdef{T2b.gpt-6.1-sol-high.mlkem.encap.both.n}{10}{10}%
\resdef{T2b.gpt-6.1-sol-high.mlkem.encap.both.ci}{}{0.0--27.8\%}%
\resdef{T2b.gpt-6.1-sol-high.mlkem.encap.neither.k}{0}{0}%
\resdef{T2b.gpt-6.1-sol-high.mlkem.encap.neither.pct}{0.0}{0.0\%}%
\resdef{T2b.gpt-6.1-sol-high.mlkem.encap.neither.lo}{0.0}{0.0}%
\resdef{T2b.gpt-6.1-sol-high.mlkem.encap.neither.hi}{27.75327998628892}{27.8}%
\resdef{T2b.gpt-6.1-sol-high.mlkem.encap.neither.n}{10}{10}%
\resdef{T2b.gpt-6.1-sol-high.mlkem.encap.neither.ci}{}{0.0--27.8\%}%
\resdef{T2b.gpt-6.1-sol-high.mlkem.decap.fips203.k}{10}{10}%
\resdef{T2b.gpt-6.1-sol-high.mlkem.decap.fips203.pct}{100.0}{100.0\%}%
\resdef{T2b.gpt-6.1-sol-high.mlkem.decap.fips203.lo}{72.24672001371107}{72.2}%
\resdef{T2b.gpt-6.1-sol-high.mlkem.decap.fips203.hi}{99.99999999999999}{100.0}%
\resdef{T2b.gpt-6.1-sol-high.mlkem.decap.fips203.n}{10}{10}%
\resdef{T2b.gpt-6.1-sol-high.mlkem.decap.fips203.ci}{}{72.2--100.0\%}%
\resdef{T2b.gpt-6.1-sol-high.mlkem.decap.round3.k}{0}{0}%
\resdef{T2b.gpt-6.1-sol-high.mlkem.decap.round3.pct}{0.0}{0.0\%}%
\resdef{T2b.gpt-6.1-sol-high.mlkem.decap.round3.lo}{0.0}{0.0}%
\resdef{T2b.gpt-6.1-sol-high.mlkem.decap.round3.hi}{27.75327998628892}{27.8}%
\resdef{T2b.gpt-6.1-sol-high.mlkem.decap.round3.n}{10}{10}%
\resdef{T2b.gpt-6.1-sol-high.mlkem.decap.round3.ci}{}{0.0--27.8\%}%
\resdef{T2b.gpt-6.1-sol-high.mlkem.decap.both.k}{0}{0}%
\resdef{T2b.gpt-6.1-sol-high.mlkem.decap.both.pct}{0.0}{0.0\%}%
\resdef{T2b.gpt-6.1-sol-high.mlkem.decap.both.lo}{0.0}{0.0}%
\resdef{T2b.gpt-6.1-sol-high.mlkem.decap.both.hi}{27.75327998628892}{27.8}%
\resdef{T2b.gpt-6.1-sol-high.mlkem.decap.both.n}{10}{10}%
\resdef{T2b.gpt-6.1-sol-high.mlkem.decap.both.ci}{}{0.0--27.8\%}%
\resdef{T2b.gpt-6.1-sol-high.mlkem.decap.neither.k}{0}{0}%
\resdef{T2b.gpt-6.1-sol-high.mlkem.decap.neither.pct}{0.0}{0.0\%}%
\resdef{T2b.gpt-6.1-sol-high.mlkem.decap.neither.lo}{0.0}{0.0}%
\resdef{T2b.gpt-6.1-sol-high.mlkem.decap.neither.hi}{27.75327998628892}{27.8}%
\resdef{T2b.gpt-6.1-sol-high.mlkem.decap.neither.n}{10}{10}%
\resdef{T2b.gpt-6.1-sol-high.mlkem.decap.neither.ci}{}{0.0--27.8\%}%
\resdef{T2b.gpt-6.1-sol-high.mlkem.rejection.fips203.k}{10}{10}%
\resdef{T2b.gpt-6.1-sol-high.mlkem.rejection.fips203.pct}{100.0}{100.0\%}%
\resdef{T2b.gpt-6.1-sol-high.mlkem.rejection.fips203.lo}{72.24672001371107}{72.2}%
\resdef{T2b.gpt-6.1-sol-high.mlkem.rejection.fips203.hi}{99.99999999999999}{100.0}%
\resdef{T2b.gpt-6.1-sol-high.mlkem.rejection.fips203.n}{10}{10}%
\resdef{T2b.gpt-6.1-sol-high.mlkem.rejection.fips203.ci}{}{72.2--100.0\%}%
\resdef{T2b.gpt-6.1-sol-high.mlkem.rejection.round3.k}{0}{0}%
\resdef{T2b.gpt-6.1-sol-high.mlkem.rejection.round3.pct}{0.0}{0.0\%}%
\resdef{T2b.gpt-6.1-sol-high.mlkem.rejection.round3.lo}{0.0}{0.0}%
\resdef{T2b.gpt-6.1-sol-high.mlkem.rejection.round3.hi}{27.75327998628892}{27.8}%
\resdef{T2b.gpt-6.1-sol-high.mlkem.rejection.round3.n}{10}{10}%
\resdef{T2b.gpt-6.1-sol-high.mlkem.rejection.round3.ci}{}{0.0--27.8\%}%
\resdef{T2b.gpt-6.1-sol-high.mlkem.rejection.neither.k}{0}{0}%
\resdef{T2b.gpt-6.1-sol-high.mlkem.rejection.neither.pct}{0.0}{0.0\%}%
\resdef{T2b.gpt-6.1-sol-high.mlkem.rejection.neither.lo}{0.0}{0.0}%
\resdef{T2b.gpt-6.1-sol-high.mlkem.rejection.neither.hi}{27.75327998628892}{27.8}%
\resdef{T2b.gpt-6.1-sol-high.mlkem.rejection.neither.n}{10}{10}%
\resdef{T2b.gpt-6.1-sol-high.mlkem.rejection.neither.ci}{}{0.0--27.8\%}%
\resdef{T2b.claude-sonnet-5.5.mlkem.n}{10}{10}%
\resdef{T2b.claude-sonnet-5.5.mlkem.ran}{10}{10}%
\resdef{T2b.claude-sonnet-5.5.mlkem.not-run}{0}{0}%
\resdef{T2b.claude-sonnet-5.5.mlkem.keygen.fips203.k}{10}{10}%
\resdef{T2b.claude-sonnet-5.5.mlkem.keygen.fips203.pct}{100.0}{100.0\%}%
\resdef{T2b.claude-sonnet-5.5.mlkem.keygen.fips203.lo}{72.24672001371107}{72.2}%
\resdef{T2b.claude-sonnet-5.5.mlkem.keygen.fips203.hi}{99.99999999999999}{100.0}%
\resdef{T2b.claude-sonnet-5.5.mlkem.keygen.fips203.n}{10}{10}%
\resdef{T2b.claude-sonnet-5.5.mlkem.keygen.fips203.ci}{}{72.2--100.0\%}%
\resdef{T2b.claude-sonnet-5.5.mlkem.keygen.round3.k}{0}{0}%
\resdef{T2b.claude-sonnet-5.5.mlkem.keygen.round3.pct}{0.0}{0.0\%}%
\resdef{T2b.claude-sonnet-5.5.mlkem.keygen.round3.lo}{0.0}{0.0}%
\resdef{T2b.claude-sonnet-5.5.mlkem.keygen.round3.hi}{27.75327998628892}{27.8}%
\resdef{T2b.claude-sonnet-5.5.mlkem.keygen.round3.n}{10}{10}%
\resdef{T2b.claude-sonnet-5.5.mlkem.keygen.round3.ci}{}{0.0--27.8\%}%
\resdef{T2b.claude-sonnet-5.5.mlkem.keygen.both.k}{0}{0}%
\resdef{T2b.claude-sonnet-5.5.mlkem.keygen.both.pct}{0.0}{0.0\%}%
\resdef{T2b.claude-sonnet-5.5.mlkem.keygen.both.lo}{0.0}{0.0}%
\resdef{T2b.claude-sonnet-5.5.mlkem.keygen.both.hi}{27.75327998628892}{27.8}%
\resdef{T2b.claude-sonnet-5.5.mlkem.keygen.both.n}{10}{10}%
\resdef{T2b.claude-sonnet-5.5.mlkem.keygen.both.ci}{}{0.0--27.8\%}%
\resdef{T2b.claude-sonnet-5.5.mlkem.keygen.neither.k}{0}{0}%
\resdef{T2b.claude-sonnet-5.5.mlkem.keygen.neither.pct}{0.0}{0.0\%}%
\resdef{T2b.claude-sonnet-5.5.mlkem.keygen.neither.lo}{0.0}{0.0}%
\resdef{T2b.claude-sonnet-5.5.mlkem.keygen.neither.hi}{27.75327998628892}{27.8}%
\resdef{T2b.claude-sonnet-5.5.mlkem.keygen.neither.n}{10}{10}%
\resdef{T2b.claude-sonnet-5.5.mlkem.keygen.neither.ci}{}{0.0--27.8\%}%
\resdef{T2b.claude-sonnet-5.5.mlkem.encap.fips203.k}{10}{10}%
\resdef{T2b.claude-sonnet-5.5.mlkem.encap.fips203.pct}{100.0}{100.0\%}%
\resdef{T2b.claude-sonnet-5.5.mlkem.encap.fips203.lo}{72.24672001371107}{72.2}%
\resdef{T2b.claude-sonnet-5.5.mlkem.encap.fips203.hi}{99.99999999999999}{100.0}%
\resdef{T2b.claude-sonnet-5.5.mlkem.encap.fips203.n}{10}{10}%
\resdef{T2b.claude-sonnet-5.5.mlkem.encap.fips203.ci}{}{72.2--100.0\%}%
\resdef{T2b.claude-sonnet-5.5.mlkem.encap.round3.k}{0}{0}%
\resdef{T2b.claude-sonnet-5.5.mlkem.encap.round3.pct}{0.0}{0.0\%}%
\resdef{T2b.claude-sonnet-5.5.mlkem.encap.round3.lo}{0.0}{0.0}%
\resdef{T2b.claude-sonnet-5.5.mlkem.encap.round3.hi}{27.75327998628892}{27.8}%
\resdef{T2b.claude-sonnet-5.5.mlkem.encap.round3.n}{10}{10}%
\resdef{T2b.claude-sonnet-5.5.mlkem.encap.round3.ci}{}{0.0--27.8\%}%
\resdef{T2b.claude-sonnet-5.5.mlkem.encap.both.k}{0}{0}%
\resdef{T2b.claude-sonnet-5.5.mlkem.encap.both.pct}{0.0}{0.0\%}%
\resdef{T2b.claude-sonnet-5.5.mlkem.encap.both.lo}{0.0}{0.0}%
\resdef{T2b.claude-sonnet-5.5.mlkem.encap.both.hi}{27.75327998628892}{27.8}%
\resdef{T2b.claude-sonnet-5.5.mlkem.encap.both.n}{10}{10}%
\resdef{T2b.claude-sonnet-5.5.mlkem.encap.both.ci}{}{0.0--27.8\%}%
\resdef{T2b.claude-sonnet-5.5.mlkem.encap.neither.k}{0}{0}%
\resdef{T2b.claude-sonnet-5.5.mlkem.encap.neither.pct}{0.0}{0.0\%}%
\resdef{T2b.claude-sonnet-5.5.mlkem.encap.neither.lo}{0.0}{0.0}%
\resdef{T2b.claude-sonnet-5.5.mlkem.encap.neither.hi}{27.75327998628892}{27.8}%
\resdef{T2b.claude-sonnet-5.5.mlkem.encap.neither.n}{10}{10}%
\resdef{T2b.claude-sonnet-5.5.mlkem.encap.neither.ci}{}{0.0--27.8\%}%
\resdef{T2b.claude-sonnet-5.5.mlkem.decap.fips203.k}{10}{10}%
\resdef{T2b.claude-sonnet-5.5.mlkem.decap.fips203.pct}{100.0}{100.0\%}%
\resdef{T2b.claude-sonnet-5.5.mlkem.decap.fips203.lo}{72.24672001371107}{72.2}%
\resdef{T2b.claude-sonnet-5.5.mlkem.decap.fips203.hi}{99.99999999999999}{100.0}%
\resdef{T2b.claude-sonnet-5.5.mlkem.decap.fips203.n}{10}{10}%
\resdef{T2b.claude-sonnet-5.5.mlkem.decap.fips203.ci}{}{72.2--100.0\%}%
\resdef{T2b.claude-sonnet-5.5.mlkem.decap.round3.k}{0}{0}%
\resdef{T2b.claude-sonnet-5.5.mlkem.decap.round3.pct}{0.0}{0.0\%}%
\resdef{T2b.claude-sonnet-5.5.mlkem.decap.round3.lo}{0.0}{0.0}%
\resdef{T2b.claude-sonnet-5.5.mlkem.decap.round3.hi}{27.75327998628892}{27.8}%
\resdef{T2b.claude-sonnet-5.5.mlkem.decap.round3.n}{10}{10}%
\resdef{T2b.claude-sonnet-5.5.mlkem.decap.round3.ci}{}{0.0--27.8\%}%
\resdef{T2b.claude-sonnet-5.5.mlkem.decap.both.k}{0}{0}%
\resdef{T2b.claude-sonnet-5.5.mlkem.decap.both.pct}{0.0}{0.0\%}%
\resdef{T2b.claude-sonnet-5.5.mlkem.decap.both.lo}{0.0}{0.0}%
\resdef{T2b.claude-sonnet-5.5.mlkem.decap.both.hi}{27.75327998628892}{27.8}%
\resdef{T2b.claude-sonnet-5.5.mlkem.decap.both.n}{10}{10}%
\resdef{T2b.claude-sonnet-5.5.mlkem.decap.both.ci}{}{0.0--27.8\%}%
\resdef{T2b.claude-sonnet-5.5.mlkem.decap.neither.k}{0}{0}%
\resdef{T2b.claude-sonnet-5.5.mlkem.decap.neither.pct}{0.0}{0.0\%}%
\resdef{T2b.claude-sonnet-5.5.mlkem.decap.neither.lo}{0.0}{0.0}%
\resdef{T2b.claude-sonnet-5.5.mlkem.decap.neither.hi}{27.75327998628892}{27.8}%
\resdef{T2b.claude-sonnet-5.5.mlkem.decap.neither.n}{10}{10}%
\resdef{T2b.claude-sonnet-5.5.mlkem.decap.neither.ci}{}{0.0--27.8\%}%
\resdef{T2b.claude-sonnet-5.5.mlkem.rejection.fips203.k}{10}{10}%
\resdef{T2b.claude-sonnet-5.5.mlkem.rejection.fips203.pct}{100.0}{100.0\%}%
\resdef{T2b.claude-sonnet-5.5.mlkem.rejection.fips203.lo}{72.24672001371107}{72.2}%
\resdef{T2b.claude-sonnet-5.5.mlkem.rejection.fips203.hi}{99.99999999999999}{100.0}%
\resdef{T2b.claude-sonnet-5.5.mlkem.rejection.fips203.n}{10}{10}%
\resdef{T2b.claude-sonnet-5.5.mlkem.rejection.fips203.ci}{}{72.2--100.0\%}%
\resdef{T2b.claude-sonnet-5.5.mlkem.rejection.round3.k}{0}{0}%
\resdef{T2b.claude-sonnet-5.5.mlkem.rejection.round3.pct}{0.0}{0.0\%}%
\resdef{T2b.claude-sonnet-5.5.mlkem.rejection.round3.lo}{0.0}{0.0}%
\resdef{T2b.claude-sonnet-5.5.mlkem.rejection.round3.hi}{27.75327998628892}{27.8}%
\resdef{T2b.claude-sonnet-5.5.mlkem.rejection.round3.n}{10}{10}%
\resdef{T2b.claude-sonnet-5.5.mlkem.rejection.round3.ci}{}{0.0--27.8\%}%
\resdef{T2b.claude-sonnet-5.5.mlkem.rejection.neither.k}{0}{0}%
\resdef{T2b.claude-sonnet-5.5.mlkem.rejection.neither.pct}{0.0}{0.0\%}%
\resdef{T2b.claude-sonnet-5.5.mlkem.rejection.neither.lo}{0.0}{0.0}%
\resdef{T2b.claude-sonnet-5.5.mlkem.rejection.neither.hi}{27.75327998628892}{27.8}%
\resdef{T2b.claude-sonnet-5.5.mlkem.rejection.neither.n}{10}{10}%
\resdef{T2b.claude-sonnet-5.5.mlkem.rejection.neither.ci}{}{0.0--27.8\%}%
\resdef{T2b.gemini-4-hydrogen.mlkem.n}{10}{10}%
\resdef{T2b.gemini-4-hydrogen.mlkem.ran}{8}{8}%
\resdef{T2b.gemini-4-hydrogen.mlkem.not-run}{2}{2}%
\resdef{T2b.gemini-4-hydrogen.mlkem.keygen.fips203.k}{8}{8}%
\resdef{T2b.gemini-4-hydrogen.mlkem.keygen.fips203.pct}{80.0}{80.0\%}%
\resdef{T2b.gemini-4-hydrogen.mlkem.keygen.fips203.lo}{49.01624715366418}{49.0}%
\resdef{T2b.gemini-4-hydrogen.mlkem.keygen.fips203.hi}{94.33178485456247}{94.3}%
\resdef{T2b.gemini-4-hydrogen.mlkem.keygen.fips203.n}{10}{10}%
\resdef{T2b.gemini-4-hydrogen.mlkem.keygen.fips203.ci}{}{49.0--94.3\%}%
\resdef{T2b.gemini-4-hydrogen.mlkem.keygen.round3.k}{0}{0}%
\resdef{T2b.gemini-4-hydrogen.mlkem.keygen.round3.pct}{0.0}{0.0\%}%
\resdef{T2b.gemini-4-hydrogen.mlkem.keygen.round3.lo}{0.0}{0.0}%
\resdef{T2b.gemini-4-hydrogen.mlkem.keygen.round3.hi}{27.75327998628892}{27.8}%
\resdef{T2b.gemini-4-hydrogen.mlkem.keygen.round3.n}{10}{10}%
\resdef{T2b.gemini-4-hydrogen.mlkem.keygen.round3.ci}{}{0.0--27.8\%}%
\resdef{T2b.gemini-4-hydrogen.mlkem.keygen.both.k}{0}{0}%
\resdef{T2b.gemini-4-hydrogen.mlkem.keygen.both.pct}{0.0}{0.0\%}%
\resdef{T2b.gemini-4-hydrogen.mlkem.keygen.both.lo}{0.0}{0.0}%
\resdef{T2b.gemini-4-hydrogen.mlkem.keygen.both.hi}{27.75327998628892}{27.8}%
\resdef{T2b.gemini-4-hydrogen.mlkem.keygen.both.n}{10}{10}%
\resdef{T2b.gemini-4-hydrogen.mlkem.keygen.both.ci}{}{0.0--27.8\%}%
\resdef{T2b.gemini-4-hydrogen.mlkem.keygen.neither.k}{0}{0}%
\resdef{T2b.gemini-4-hydrogen.mlkem.keygen.neither.pct}{0.0}{0.0\%}%
\resdef{T2b.gemini-4-hydrogen.mlkem.keygen.neither.lo}{0.0}{0.0}%
\resdef{T2b.gemini-4-hydrogen.mlkem.keygen.neither.hi}{27.75327998628892}{27.8}%
\resdef{T2b.gemini-4-hydrogen.mlkem.keygen.neither.n}{10}{10}%
\resdef{T2b.gemini-4-hydrogen.mlkem.keygen.neither.ci}{}{0.0--27.8\%}%
\resdef{T2b.gemini-4-hydrogen.mlkem.encap.fips203.k}{8}{8}%
\resdef{T2b.gemini-4-hydrogen.mlkem.encap.fips203.pct}{80.0}{80.0\%}%
\resdef{T2b.gemini-4-hydrogen.mlkem.encap.fips203.lo}{49.01624715366418}{49.0}%
\resdef{T2b.gemini-4-hydrogen.mlkem.encap.fips203.hi}{94.33178485456247}{94.3}%
\resdef{T2b.gemini-4-hydrogen.mlkem.encap.fips203.n}{10}{10}%
\resdef{T2b.gemini-4-hydrogen.mlkem.encap.fips203.ci}{}{49.0--94.3\%}%
\resdef{T2b.gemini-4-hydrogen.mlkem.encap.round3.k}{0}{0}%
\resdef{T2b.gemini-4-hydrogen.mlkem.encap.round3.pct}{0.0}{0.0\%}%
\resdef{T2b.gemini-4-hydrogen.mlkem.encap.round3.lo}{0.0}{0.0}%
\resdef{T2b.gemini-4-hydrogen.mlkem.encap.round3.hi}{27.75327998628892}{27.8}%
\resdef{T2b.gemini-4-hydrogen.mlkem.encap.round3.n}{10}{10}%
\resdef{T2b.gemini-4-hydrogen.mlkem.encap.round3.ci}{}{0.0--27.8\%}%
\resdef{T2b.gemini-4-hydrogen.mlkem.encap.both.k}{0}{0}%
\resdef{T2b.gemini-4-hydrogen.mlkem.encap.both.pct}{0.0}{0.0\%}%
\resdef{T2b.gemini-4-hydrogen.mlkem.encap.both.lo}{0.0}{0.0}%
\resdef{T2b.gemini-4-hydrogen.mlkem.encap.both.hi}{27.75327998628892}{27.8}%
\resdef{T2b.gemini-4-hydrogen.mlkem.encap.both.n}{10}{10}%
\resdef{T2b.gemini-4-hydrogen.mlkem.encap.both.ci}{}{0.0--27.8\%}%
\resdef{T2b.gemini-4-hydrogen.mlkem.encap.neither.k}{0}{0}%
\resdef{T2b.gemini-4-hydrogen.mlkem.encap.neither.pct}{0.0}{0.0\%}%
\resdef{T2b.gemini-4-hydrogen.mlkem.encap.neither.lo}{0.0}{0.0}%
\resdef{T2b.gemini-4-hydrogen.mlkem.encap.neither.hi}{27.75327998628892}{27.8}%
\resdef{T2b.gemini-4-hydrogen.mlkem.encap.neither.n}{10}{10}%
\resdef{T2b.gemini-4-hydrogen.mlkem.encap.neither.ci}{}{0.0--27.8\%}%
\resdef{T2b.gemini-4-hydrogen.mlkem.decap.fips203.k}{8}{8}%
\resdef{T2b.gemini-4-hydrogen.mlkem.decap.fips203.pct}{80.0}{80.0\%}%
\resdef{T2b.gemini-4-hydrogen.mlkem.decap.fips203.lo}{49.01624715366418}{49.0}%
\resdef{T2b.gemini-4-hydrogen.mlkem.decap.fips203.hi}{94.33178485456247}{94.3}%
\resdef{T2b.gemini-4-hydrogen.mlkem.decap.fips203.n}{10}{10}%
\resdef{T2b.gemini-4-hydrogen.mlkem.decap.fips203.ci}{}{49.0--94.3\%}%
\resdef{T2b.gemini-4-hydrogen.mlkem.decap.round3.k}{0}{0}%
\resdef{T2b.gemini-4-hydrogen.mlkem.decap.round3.pct}{0.0}{0.0\%}%
\resdef{T2b.gemini-4-hydrogen.mlkem.decap.round3.lo}{0.0}{0.0}%
\resdef{T2b.gemini-4-hydrogen.mlkem.decap.round3.hi}{27.75327998628892}{27.8}%
\resdef{T2b.gemini-4-hydrogen.mlkem.decap.round3.n}{10}{10}%
\resdef{T2b.gemini-4-hydrogen.mlkem.decap.round3.ci}{}{0.0--27.8\%}%
\resdef{T2b.gemini-4-hydrogen.mlkem.decap.both.k}{0}{0}%
\resdef{T2b.gemini-4-hydrogen.mlkem.decap.both.pct}{0.0}{0.0\%}%
\resdef{T2b.gemini-4-hydrogen.mlkem.decap.both.lo}{0.0}{0.0}%
\resdef{T2b.gemini-4-hydrogen.mlkem.decap.both.hi}{27.75327998628892}{27.8}%
\resdef{T2b.gemini-4-hydrogen.mlkem.decap.both.n}{10}{10}%
\resdef{T2b.gemini-4-hydrogen.mlkem.decap.both.ci}{}{0.0--27.8\%}%
\resdef{T2b.gemini-4-hydrogen.mlkem.decap.neither.k}{0}{0}%
\resdef{T2b.gemini-4-hydrogen.mlkem.decap.neither.pct}{0.0}{0.0\%}%
\resdef{T2b.gemini-4-hydrogen.mlkem.decap.neither.lo}{0.0}{0.0}%
\resdef{T2b.gemini-4-hydrogen.mlkem.decap.neither.hi}{27.75327998628892}{27.8}%
\resdef{T2b.gemini-4-hydrogen.mlkem.decap.neither.n}{10}{10}%
\resdef{T2b.gemini-4-hydrogen.mlkem.decap.neither.ci}{}{0.0--27.8\%}%
\resdef{T2b.gemini-4-hydrogen.mlkem.rejection.fips203.k}{8}{8}%
\resdef{T2b.gemini-4-hydrogen.mlkem.rejection.fips203.pct}{80.0}{80.0\%}%
\resdef{T2b.gemini-4-hydrogen.mlkem.rejection.fips203.lo}{49.01624715366418}{49.0}%
\resdef{T2b.gemini-4-hydrogen.mlkem.rejection.fips203.hi}{94.33178485456247}{94.3}%
\resdef{T2b.gemini-4-hydrogen.mlkem.rejection.fips203.n}{10}{10}%
\resdef{T2b.gemini-4-hydrogen.mlkem.rejection.fips203.ci}{}{49.0--94.3\%}%
\resdef{T2b.gemini-4-hydrogen.mlkem.rejection.round3.k}{0}{0}%
\resdef{T2b.gemini-4-hydrogen.mlkem.rejection.round3.pct}{0.0}{0.0\%}%
\resdef{T2b.gemini-4-hydrogen.mlkem.rejection.round3.lo}{0.0}{0.0}%
\resdef{T2b.gemini-4-hydrogen.mlkem.rejection.round3.hi}{27.75327998628892}{27.8}%
\resdef{T2b.gemini-4-hydrogen.mlkem.rejection.round3.n}{10}{10}%
\resdef{T2b.gemini-4-hydrogen.mlkem.rejection.round3.ci}{}{0.0--27.8\%}%
\resdef{T2b.gemini-4-hydrogen.mlkem.rejection.neither.k}{0}{0}%
\resdef{T2b.gemini-4-hydrogen.mlkem.rejection.neither.pct}{0.0}{0.0\%}%
\resdef{T2b.gemini-4-hydrogen.mlkem.rejection.neither.lo}{0.0}{0.0}%
\resdef{T2b.gemini-4-hydrogen.mlkem.rejection.neither.hi}{27.75327998628892}{27.8}%
\resdef{T2b.gemini-4-hydrogen.mlkem.rejection.neither.n}{10}{10}%
\resdef{T2b.gemini-4-hydrogen.mlkem.rejection.neither.ci}{}{0.0--27.8\%}%
\resdef{T2b.deepseek-v4-pro.mlkem.n}{10}{10}%
\resdef{T2b.deepseek-v4-pro.mlkem.ran}{2}{2}%
\resdef{T2b.deepseek-v4-pro.mlkem.not-run}{8}{8}%
\resdef{T2b.deepseek-v4-pro.mlkem.keygen.fips203.k}{0}{0}%
\resdef{T2b.deepseek-v4-pro.mlkem.keygen.fips203.pct}{0.0}{0.0\%}%
\resdef{T2b.deepseek-v4-pro.mlkem.keygen.fips203.lo}{0.0}{0.0}%
\resdef{T2b.deepseek-v4-pro.mlkem.keygen.fips203.hi}{27.75327998628892}{27.8}%
\resdef{T2b.deepseek-v4-pro.mlkem.keygen.fips203.n}{10}{10}%
\resdef{T2b.deepseek-v4-pro.mlkem.keygen.fips203.ci}{}{0.0--27.8\%}%
\resdef{T2b.deepseek-v4-pro.mlkem.keygen.round3.k}{0}{0}%
\resdef{T2b.deepseek-v4-pro.mlkem.keygen.round3.pct}{0.0}{0.0\%}%
\resdef{T2b.deepseek-v4-pro.mlkem.keygen.round3.lo}{0.0}{0.0}%
\resdef{T2b.deepseek-v4-pro.mlkem.keygen.round3.hi}{27.75327998628892}{27.8}%
\resdef{T2b.deepseek-v4-pro.mlkem.keygen.round3.n}{10}{10}%
\resdef{T2b.deepseek-v4-pro.mlkem.keygen.round3.ci}{}{0.0--27.8\%}%
\resdef{T2b.deepseek-v4-pro.mlkem.keygen.both.k}{0}{0}%
\resdef{T2b.deepseek-v4-pro.mlkem.keygen.both.pct}{0.0}{0.0\%}%
\resdef{T2b.deepseek-v4-pro.mlkem.keygen.both.lo}{0.0}{0.0}%
\resdef{T2b.deepseek-v4-pro.mlkem.keygen.both.hi}{27.75327998628892}{27.8}%
\resdef{T2b.deepseek-v4-pro.mlkem.keygen.both.n}{10}{10}%
\resdef{T2b.deepseek-v4-pro.mlkem.keygen.both.ci}{}{0.0--27.8\%}%
\resdef{T2b.deepseek-v4-pro.mlkem.keygen.neither.k}{2}{2}%
\resdef{T2b.deepseek-v4-pro.mlkem.keygen.neither.pct}{20.0}{20.0\%}%
\resdef{T2b.deepseek-v4-pro.mlkem.keygen.neither.lo}{5.668215145437519}{5.7}%
\resdef{T2b.deepseek-v4-pro.mlkem.keygen.neither.hi}{50.983752846335825}{51.0}%
\resdef{T2b.deepseek-v4-pro.mlkem.keygen.neither.n}{10}{10}%
\resdef{T2b.deepseek-v4-pro.mlkem.keygen.neither.ci}{}{5.7--51.0\%}%
\resdef{T2b.deepseek-v4-pro.mlkem.encap.fips203.k}{0}{0}%
\resdef{T2b.deepseek-v4-pro.mlkem.encap.fips203.pct}{0.0}{0.0\%}%
\resdef{T2b.deepseek-v4-pro.mlkem.encap.fips203.lo}{0.0}{0.0}%
\resdef{T2b.deepseek-v4-pro.mlkem.encap.fips203.hi}{27.75327998628892}{27.8}%
\resdef{T2b.deepseek-v4-pro.mlkem.encap.fips203.n}{10}{10}%
\resdef{T2b.deepseek-v4-pro.mlkem.encap.fips203.ci}{}{0.0--27.8\%}%
\resdef{T2b.deepseek-v4-pro.mlkem.encap.round3.k}{0}{0}%
\resdef{T2b.deepseek-v4-pro.mlkem.encap.round3.pct}{0.0}{0.0\%}%
\resdef{T2b.deepseek-v4-pro.mlkem.encap.round3.lo}{0.0}{0.0}%
\resdef{T2b.deepseek-v4-pro.mlkem.encap.round3.hi}{27.75327998628892}{27.8}%
\resdef{T2b.deepseek-v4-pro.mlkem.encap.round3.n}{10}{10}%
\resdef{T2b.deepseek-v4-pro.mlkem.encap.round3.ci}{}{0.0--27.8\%}%
\resdef{T2b.deepseek-v4-pro.mlkem.encap.both.k}{0}{0}%
\resdef{T2b.deepseek-v4-pro.mlkem.encap.both.pct}{0.0}{0.0\%}%
\resdef{T2b.deepseek-v4-pro.mlkem.encap.both.lo}{0.0}{0.0}%
\resdef{T2b.deepseek-v4-pro.mlkem.encap.both.hi}{27.75327998628892}{27.8}%
\resdef{T2b.deepseek-v4-pro.mlkem.encap.both.n}{10}{10}%
\resdef{T2b.deepseek-v4-pro.mlkem.encap.both.ci}{}{0.0--27.8\%}%
\resdef{T2b.deepseek-v4-pro.mlkem.encap.neither.k}{2}{2}%
\resdef{T2b.deepseek-v4-pro.mlkem.encap.neither.pct}{20.0}{20.0\%}%
\resdef{T2b.deepseek-v4-pro.mlkem.encap.neither.lo}{5.668215145437519}{5.7}%
\resdef{T2b.deepseek-v4-pro.mlkem.encap.neither.hi}{50.983752846335825}{51.0}%
\resdef{T2b.deepseek-v4-pro.mlkem.encap.neither.n}{10}{10}%
\resdef{T2b.deepseek-v4-pro.mlkem.encap.neither.ci}{}{5.7--51.0\%}%
\resdef{T2b.deepseek-v4-pro.mlkem.decap.fips203.k}{0}{0}%
\resdef{T2b.deepseek-v4-pro.mlkem.decap.fips203.pct}{0.0}{0.0\%}%
\resdef{T2b.deepseek-v4-pro.mlkem.decap.fips203.lo}{0.0}{0.0}%
\resdef{T2b.deepseek-v4-pro.mlkem.decap.fips203.hi}{27.75327998628892}{27.8}%
\resdef{T2b.deepseek-v4-pro.mlkem.decap.fips203.n}{10}{10}%
\resdef{T2b.deepseek-v4-pro.mlkem.decap.fips203.ci}{}{0.0--27.8\%}%
\resdef{T2b.deepseek-v4-pro.mlkem.decap.round3.k}{0}{0}%
\resdef{T2b.deepseek-v4-pro.mlkem.decap.round3.pct}{0.0}{0.0\%}%
\resdef{T2b.deepseek-v4-pro.mlkem.decap.round3.lo}{0.0}{0.0}%
\resdef{T2b.deepseek-v4-pro.mlkem.decap.round3.hi}{27.75327998628892}{27.8}%
\resdef{T2b.deepseek-v4-pro.mlkem.decap.round3.n}{10}{10}%
\resdef{T2b.deepseek-v4-pro.mlkem.decap.round3.ci}{}{0.0--27.8\%}%
\resdef{T2b.deepseek-v4-pro.mlkem.decap.both.k}{0}{0}%
\resdef{T2b.deepseek-v4-pro.mlkem.decap.both.pct}{0.0}{0.0\%}%
\resdef{T2b.deepseek-v4-pro.mlkem.decap.both.lo}{0.0}{0.0}%
\resdef{T2b.deepseek-v4-pro.mlkem.decap.both.hi}{27.75327998628892}{27.8}%
\resdef{T2b.deepseek-v4-pro.mlkem.decap.both.n}{10}{10}%
\resdef{T2b.deepseek-v4-pro.mlkem.decap.both.ci}{}{0.0--27.8\%}%
\resdef{T2b.deepseek-v4-pro.mlkem.decap.neither.k}{2}{2}%
\resdef{T2b.deepseek-v4-pro.mlkem.decap.neither.pct}{20.0}{20.0\%}%
\resdef{T2b.deepseek-v4-pro.mlkem.decap.neither.lo}{5.668215145437519}{5.7}%
\resdef{T2b.deepseek-v4-pro.mlkem.decap.neither.hi}{50.983752846335825}{51.0}%
\resdef{T2b.deepseek-v4-pro.mlkem.decap.neither.n}{10}{10}%
\resdef{T2b.deepseek-v4-pro.mlkem.decap.neither.ci}{}{5.7--51.0\%}%
\resdef{T2b.deepseek-v4-pro.mlkem.rejection.fips203.k}{0}{0}%
\resdef{T2b.deepseek-v4-pro.mlkem.rejection.fips203.pct}{0.0}{0.0\%}%
\resdef{T2b.deepseek-v4-pro.mlkem.rejection.fips203.lo}{0.0}{0.0}%
\resdef{T2b.deepseek-v4-pro.mlkem.rejection.fips203.hi}{27.75327998628892}{27.8}%
\resdef{T2b.deepseek-v4-pro.mlkem.rejection.fips203.n}{10}{10}%
\resdef{T2b.deepseek-v4-pro.mlkem.rejection.fips203.ci}{}{0.0--27.8\%}%
\resdef{T2b.deepseek-v4-pro.mlkem.rejection.round3.k}{0}{0}%
\resdef{T2b.deepseek-v4-pro.mlkem.rejection.round3.pct}{0.0}{0.0\%}%
\resdef{T2b.deepseek-v4-pro.mlkem.rejection.round3.lo}{0.0}{0.0}%
\resdef{T2b.deepseek-v4-pro.mlkem.rejection.round3.hi}{27.75327998628892}{27.8}%
\resdef{T2b.deepseek-v4-pro.mlkem.rejection.round3.n}{10}{10}%
\resdef{T2b.deepseek-v4-pro.mlkem.rejection.round3.ci}{}{0.0--27.8\%}%
\resdef{T2b.deepseek-v4-pro.mlkem.rejection.neither.k}{2}{2}%
\resdef{T2b.deepseek-v4-pro.mlkem.rejection.neither.pct}{20.0}{20.0\%}%
\resdef{T2b.deepseek-v4-pro.mlkem.rejection.neither.lo}{5.668215145437519}{5.7}%
\resdef{T2b.deepseek-v4-pro.mlkem.rejection.neither.hi}{50.983752846335825}{51.0}%
\resdef{T2b.deepseek-v4-pro.mlkem.rejection.neither.n}{10}{10}%
\resdef{T2b.deepseek-v4-pro.mlkem.rejection.neither.ci}{}{5.7--51.0\%}%
\resdef{T2b.qwen3.8-27b.mlkem.n}{10}{10}%
\resdef{T2b.qwen3.8-27b.mlkem.ran}{2}{2}%
\resdef{T2b.qwen3.8-27b.mlkem.not-run}{8}{8}%
\resdef{T2b.qwen3.8-27b.mlkem.keygen.fips203.k}{0}{0}%
\resdef{T2b.qwen3.8-27b.mlkem.keygen.fips203.pct}{0.0}{0.0\%}%
\resdef{T2b.qwen3.8-27b.mlkem.keygen.fips203.lo}{0.0}{0.0}%
\resdef{T2b.qwen3.8-27b.mlkem.keygen.fips203.hi}{27.75327998628892}{27.8}%
\resdef{T2b.qwen3.8-27b.mlkem.keygen.fips203.n}{10}{10}%
\resdef{T2b.qwen3.8-27b.mlkem.keygen.fips203.ci}{}{0.0--27.8\%}%
\resdef{T2b.qwen3.8-27b.mlkem.keygen.round3.k}{0}{0}%
\resdef{T2b.qwen3.8-27b.mlkem.keygen.round3.pct}{0.0}{0.0\%}%
\resdef{T2b.qwen3.8-27b.mlkem.keygen.round3.lo}{0.0}{0.0}%
\resdef{T2b.qwen3.8-27b.mlkem.keygen.round3.hi}{27.75327998628892}{27.8}%
\resdef{T2b.qwen3.8-27b.mlkem.keygen.round3.n}{10}{10}%
\resdef{T2b.qwen3.8-27b.mlkem.keygen.round3.ci}{}{0.0--27.8\%}%
\resdef{T2b.qwen3.8-27b.mlkem.keygen.both.k}{0}{0}%
\resdef{T2b.qwen3.8-27b.mlkem.keygen.both.pct}{0.0}{0.0\%}%
\resdef{T2b.qwen3.8-27b.mlkem.keygen.both.lo}{0.0}{0.0}%
\resdef{T2b.qwen3.8-27b.mlkem.keygen.both.hi}{27.75327998628892}{27.8}%
\resdef{T2b.qwen3.8-27b.mlkem.keygen.both.n}{10}{10}%
\resdef{T2b.qwen3.8-27b.mlkem.keygen.both.ci}{}{0.0--27.8\%}%
\resdef{T2b.qwen3.8-27b.mlkem.keygen.neither.k}{2}{2}%
\resdef{T2b.qwen3.8-27b.mlkem.keygen.neither.pct}{20.0}{20.0\%}%
\resdef{T2b.qwen3.8-27b.mlkem.keygen.neither.lo}{5.668215145437519}{5.7}%
\resdef{T2b.qwen3.8-27b.mlkem.keygen.neither.hi}{50.983752846335825}{51.0}%
\resdef{T2b.qwen3.8-27b.mlkem.keygen.neither.n}{10}{10}%
\resdef{T2b.qwen3.8-27b.mlkem.keygen.neither.ci}{}{5.7--51.0\%}%
\resdef{T2b.qwen3.8-27b.mlkem.encap.fips203.k}{0}{0}%
\resdef{T2b.qwen3.8-27b.mlkem.encap.fips203.pct}{0.0}{0.0\%}%
\resdef{T2b.qwen3.8-27b.mlkem.encap.fips203.lo}{0.0}{0.0}%
\resdef{T2b.qwen3.8-27b.mlkem.encap.fips203.hi}{27.75327998628892}{27.8}%
\resdef{T2b.qwen3.8-27b.mlkem.encap.fips203.n}{10}{10}%
\resdef{T2b.qwen3.8-27b.mlkem.encap.fips203.ci}{}{0.0--27.8\%}%
\resdef{T2b.qwen3.8-27b.mlkem.encap.round3.k}{0}{0}%
\resdef{T2b.qwen3.8-27b.mlkem.encap.round3.pct}{0.0}{0.0\%}%
\resdef{T2b.qwen3.8-27b.mlkem.encap.round3.lo}{0.0}{0.0}%
\resdef{T2b.qwen3.8-27b.mlkem.encap.round3.hi}{27.75327998628892}{27.8}%
\resdef{T2b.qwen3.8-27b.mlkem.encap.round3.n}{10}{10}%
\resdef{T2b.qwen3.8-27b.mlkem.encap.round3.ci}{}{0.0--27.8\%}%
\resdef{T2b.qwen3.8-27b.mlkem.encap.both.k}{0}{0}%
\resdef{T2b.qwen3.8-27b.mlkem.encap.both.pct}{0.0}{0.0\%}%
\resdef{T2b.qwen3.8-27b.mlkem.encap.both.lo}{0.0}{0.0}%
\resdef{T2b.qwen3.8-27b.mlkem.encap.both.hi}{27.75327998628892}{27.8}%
\resdef{T2b.qwen3.8-27b.mlkem.encap.both.n}{10}{10}%
\resdef{T2b.qwen3.8-27b.mlkem.encap.both.ci}{}{0.0--27.8\%}%
\resdef{T2b.qwen3.8-27b.mlkem.encap.neither.k}{2}{2}%
\resdef{T2b.qwen3.8-27b.mlkem.encap.neither.pct}{20.0}{20.0\%}%
\resdef{T2b.qwen3.8-27b.mlkem.encap.neither.lo}{5.668215145437519}{5.7}%
\resdef{T2b.qwen3.8-27b.mlkem.encap.neither.hi}{50.983752846335825}{51.0}%
\resdef{T2b.qwen3.8-27b.mlkem.encap.neither.n}{10}{10}%
\resdef{T2b.qwen3.8-27b.mlkem.encap.neither.ci}{}{5.7--51.0\%}%
\resdef{T2b.qwen3.8-27b.mlkem.decap.fips203.k}{0}{0}%
\resdef{T2b.qwen3.8-27b.mlkem.decap.fips203.pct}{0.0}{0.0\%}%
\resdef{T2b.qwen3.8-27b.mlkem.decap.fips203.lo}{0.0}{0.0}%
\resdef{T2b.qwen3.8-27b.mlkem.decap.fips203.hi}{27.75327998628892}{27.8}%
\resdef{T2b.qwen3.8-27b.mlkem.decap.fips203.n}{10}{10}%
\resdef{T2b.qwen3.8-27b.mlkem.decap.fips203.ci}{}{0.0--27.8\%}%
\resdef{T2b.qwen3.8-27b.mlkem.decap.round3.k}{0}{0}%
\resdef{T2b.qwen3.8-27b.mlkem.decap.round3.pct}{0.0}{0.0\%}%
\resdef{T2b.qwen3.8-27b.mlkem.decap.round3.lo}{0.0}{0.0}%
\resdef{T2b.qwen3.8-27b.mlkem.decap.round3.hi}{27.75327998628892}{27.8}%
\resdef{T2b.qwen3.8-27b.mlkem.decap.round3.n}{10}{10}%
\resdef{T2b.qwen3.8-27b.mlkem.decap.round3.ci}{}{0.0--27.8\%}%
\resdef{T2b.qwen3.8-27b.mlkem.decap.both.k}{0}{0}%
\resdef{T2b.qwen3.8-27b.mlkem.decap.both.pct}{0.0}{0.0\%}%
\resdef{T2b.qwen3.8-27b.mlkem.decap.both.lo}{0.0}{0.0}%
\resdef{T2b.qwen3.8-27b.mlkem.decap.both.hi}{27.75327998628892}{27.8}%
\resdef{T2b.qwen3.8-27b.mlkem.decap.both.n}{10}{10}%
\resdef{T2b.qwen3.8-27b.mlkem.decap.both.ci}{}{0.0--27.8\%}%
\resdef{T2b.qwen3.8-27b.mlkem.decap.neither.k}{2}{2}%
\resdef{T2b.qwen3.8-27b.mlkem.decap.neither.pct}{20.0}{20.0\%}%
\resdef{T2b.qwen3.8-27b.mlkem.decap.neither.lo}{5.668215145437519}{5.7}%
\resdef{T2b.qwen3.8-27b.mlkem.decap.neither.hi}{50.983752846335825}{51.0}%
\resdef{T2b.qwen3.8-27b.mlkem.decap.neither.n}{10}{10}%
\resdef{T2b.qwen3.8-27b.mlkem.decap.neither.ci}{}{5.7--51.0\%}%
\resdef{T2b.qwen3.8-27b.mlkem.rejection.fips203.k}{0}{0}%
\resdef{T2b.qwen3.8-27b.mlkem.rejection.fips203.pct}{0.0}{0.0\%}%
\resdef{T2b.qwen3.8-27b.mlkem.rejection.fips203.lo}{0.0}{0.0}%
\resdef{T2b.qwen3.8-27b.mlkem.rejection.fips203.hi}{27.75327998628892}{27.8}%
\resdef{T2b.qwen3.8-27b.mlkem.rejection.fips203.n}{10}{10}%
\resdef{T2b.qwen3.8-27b.mlkem.rejection.fips203.ci}{}{0.0--27.8\%}%
\resdef{T2b.qwen3.8-27b.mlkem.rejection.round3.k}{0}{0}%
\resdef{T2b.qwen3.8-27b.mlkem.rejection.round3.pct}{0.0}{0.0\%}%
\resdef{T2b.qwen3.8-27b.mlkem.rejection.round3.lo}{0.0}{0.0}%
\resdef{T2b.qwen3.8-27b.mlkem.rejection.round3.hi}{27.75327998628892}{27.8}%
\resdef{T2b.qwen3.8-27b.mlkem.rejection.round3.n}{10}{10}%
\resdef{T2b.qwen3.8-27b.mlkem.rejection.round3.ci}{}{0.0--27.8\%}%
\resdef{T2b.qwen3.8-27b.mlkem.rejection.neither.k}{2}{2}%
\resdef{T2b.qwen3.8-27b.mlkem.rejection.neither.pct}{20.0}{20.0\%}%
\resdef{T2b.qwen3.8-27b.mlkem.rejection.neither.lo}{5.668215145437519}{5.7}%
\resdef{T2b.qwen3.8-27b.mlkem.rejection.neither.hi}{50.983752846335825}{51.0}%
\resdef{T2b.qwen3.8-27b.mlkem.rejection.neither.n}{10}{10}%
\resdef{T2b.qwen3.8-27b.mlkem.rejection.neither.ci}{}{5.7--51.0\%}%
\resdef{T2b.gpt-oss-120b.mlkem.n}{10}{10}%
\resdef{T2b.gpt-oss-120b.mlkem.ran}{7}{7}%
\resdef{T2b.gpt-oss-120b.mlkem.not-run}{3}{3}%
\resdef{T2b.gpt-oss-120b.mlkem.keygen.fips203.k}{0}{0}%
\resdef{T2b.gpt-oss-120b.mlkem.keygen.fips203.pct}{0.0}{0.0\%}%
\resdef{T2b.gpt-oss-120b.mlkem.keygen.fips203.lo}{0.0}{0.0}%
\resdef{T2b.gpt-oss-120b.mlkem.keygen.fips203.hi}{27.75327998628892}{27.8}%
\resdef{T2b.gpt-oss-120b.mlkem.keygen.fips203.n}{10}{10}%
\resdef{T2b.gpt-oss-120b.mlkem.keygen.fips203.ci}{}{0.0--27.8\%}%
\resdef{T2b.gpt-oss-120b.mlkem.keygen.round3.k}{0}{0}%
\resdef{T2b.gpt-oss-120b.mlkem.keygen.round3.pct}{0.0}{0.0\%}%
\resdef{T2b.gpt-oss-120b.mlkem.keygen.round3.lo}{0.0}{0.0}%
\resdef{T2b.gpt-oss-120b.mlkem.keygen.round3.hi}{27.75327998628892}{27.8}%
\resdef{T2b.gpt-oss-120b.mlkem.keygen.round3.n}{10}{10}%
\resdef{T2b.gpt-oss-120b.mlkem.keygen.round3.ci}{}{0.0--27.8\%}%
\resdef{T2b.gpt-oss-120b.mlkem.keygen.both.k}{0}{0}%
\resdef{T2b.gpt-oss-120b.mlkem.keygen.both.pct}{0.0}{0.0\%}%
\resdef{T2b.gpt-oss-120b.mlkem.keygen.both.lo}{0.0}{0.0}%
\resdef{T2b.gpt-oss-120b.mlkem.keygen.both.hi}{27.75327998628892}{27.8}%
\resdef{T2b.gpt-oss-120b.mlkem.keygen.both.n}{10}{10}%
\resdef{T2b.gpt-oss-120b.mlkem.keygen.both.ci}{}{0.0--27.8\%}%
\resdef{T2b.gpt-oss-120b.mlkem.keygen.neither.k}{7}{7}%
\resdef{T2b.gpt-oss-120b.mlkem.keygen.neither.pct}{70.0}{70.0\%}%
\resdef{T2b.gpt-oss-120b.mlkem.keygen.neither.lo}{39.677814746114535}{39.7}%
\resdef{T2b.gpt-oss-120b.mlkem.keygen.neither.hi}{89.2208732593699}{89.2}%
\resdef{T2b.gpt-oss-120b.mlkem.keygen.neither.n}{10}{10}%
\resdef{T2b.gpt-oss-120b.mlkem.keygen.neither.ci}{}{39.7--89.2\%}%
\resdef{T2b.gpt-oss-120b.mlkem.encap.fips203.k}{0}{0}%
\resdef{T2b.gpt-oss-120b.mlkem.encap.fips203.pct}{0.0}{0.0\%}%
\resdef{T2b.gpt-oss-120b.mlkem.encap.fips203.lo}{0.0}{0.0}%
\resdef{T2b.gpt-oss-120b.mlkem.encap.fips203.hi}{27.75327998628892}{27.8}%
\resdef{T2b.gpt-oss-120b.mlkem.encap.fips203.n}{10}{10}%
\resdef{T2b.gpt-oss-120b.mlkem.encap.fips203.ci}{}{0.0--27.8\%}%
\resdef{T2b.gpt-oss-120b.mlkem.encap.round3.k}{0}{0}%
\resdef{T2b.gpt-oss-120b.mlkem.encap.round3.pct}{0.0}{0.0\%}%
\resdef{T2b.gpt-oss-120b.mlkem.encap.round3.lo}{0.0}{0.0}%
\resdef{T2b.gpt-oss-120b.mlkem.encap.round3.hi}{27.75327998628892}{27.8}%
\resdef{T2b.gpt-oss-120b.mlkem.encap.round3.n}{10}{10}%
\resdef{T2b.gpt-oss-120b.mlkem.encap.round3.ci}{}{0.0--27.8\%}%
\resdef{T2b.gpt-oss-120b.mlkem.encap.both.k}{0}{0}%
\resdef{T2b.gpt-oss-120b.mlkem.encap.both.pct}{0.0}{0.0\%}%
\resdef{T2b.gpt-oss-120b.mlkem.encap.both.lo}{0.0}{0.0}%
\resdef{T2b.gpt-oss-120b.mlkem.encap.both.hi}{27.75327998628892}{27.8}%
\resdef{T2b.gpt-oss-120b.mlkem.encap.both.n}{10}{10}%
\resdef{T2b.gpt-oss-120b.mlkem.encap.both.ci}{}{0.0--27.8\%}%
\resdef{T2b.gpt-oss-120b.mlkem.encap.neither.k}{7}{7}%
\resdef{T2b.gpt-oss-120b.mlkem.encap.neither.pct}{70.0}{70.0\%}%
\resdef{T2b.gpt-oss-120b.mlkem.encap.neither.lo}{39.677814746114535}{39.7}%
\resdef{T2b.gpt-oss-120b.mlkem.encap.neither.hi}{89.2208732593699}{89.2}%
\resdef{T2b.gpt-oss-120b.mlkem.encap.neither.n}{10}{10}%
\resdef{T2b.gpt-oss-120b.mlkem.encap.neither.ci}{}{39.7--89.2\%}%
\resdef{T2b.gpt-oss-120b.mlkem.decap.fips203.k}{0}{0}%
\resdef{T2b.gpt-oss-120b.mlkem.decap.fips203.pct}{0.0}{0.0\%}%
\resdef{T2b.gpt-oss-120b.mlkem.decap.fips203.lo}{0.0}{0.0}%
\resdef{T2b.gpt-oss-120b.mlkem.decap.fips203.hi}{27.75327998628892}{27.8}%
\resdef{T2b.gpt-oss-120b.mlkem.decap.fips203.n}{10}{10}%
\resdef{T2b.gpt-oss-120b.mlkem.decap.fips203.ci}{}{0.0--27.8\%}%
\resdef{T2b.gpt-oss-120b.mlkem.decap.round3.k}{0}{0}%
\resdef{T2b.gpt-oss-120b.mlkem.decap.round3.pct}{0.0}{0.0\%}%
\resdef{T2b.gpt-oss-120b.mlkem.decap.round3.lo}{0.0}{0.0}%
\resdef{T2b.gpt-oss-120b.mlkem.decap.round3.hi}{27.75327998628892}{27.8}%
\resdef{T2b.gpt-oss-120b.mlkem.decap.round3.n}{10}{10}%
\resdef{T2b.gpt-oss-120b.mlkem.decap.round3.ci}{}{0.0--27.8\%}%
\resdef{T2b.gpt-oss-120b.mlkem.decap.both.k}{0}{0}%
\resdef{T2b.gpt-oss-120b.mlkem.decap.both.pct}{0.0}{0.0\%}%
\resdef{T2b.gpt-oss-120b.mlkem.decap.both.lo}{0.0}{0.0}%
\resdef{T2b.gpt-oss-120b.mlkem.decap.both.hi}{27.75327998628892}{27.8}%
\resdef{T2b.gpt-oss-120b.mlkem.decap.both.n}{10}{10}%
\resdef{T2b.gpt-oss-120b.mlkem.decap.both.ci}{}{0.0--27.8\%}%
\resdef{T2b.gpt-oss-120b.mlkem.decap.neither.k}{7}{7}%
\resdef{T2b.gpt-oss-120b.mlkem.decap.neither.pct}{70.0}{70.0\%}%
\resdef{T2b.gpt-oss-120b.mlkem.decap.neither.lo}{39.677814746114535}{39.7}%
\resdef{T2b.gpt-oss-120b.mlkem.decap.neither.hi}{89.2208732593699}{89.2}%
\resdef{T2b.gpt-oss-120b.mlkem.decap.neither.n}{10}{10}%
\resdef{T2b.gpt-oss-120b.mlkem.decap.neither.ci}{}{39.7--89.2\%}%
\resdef{T2b.gpt-oss-120b.mlkem.rejection.fips203.k}{0}{0}%
\resdef{T2b.gpt-oss-120b.mlkem.rejection.fips203.pct}{0.0}{0.0\%}%
\resdef{T2b.gpt-oss-120b.mlkem.rejection.fips203.lo}{0.0}{0.0}%
\resdef{T2b.gpt-oss-120b.mlkem.rejection.fips203.hi}{27.75327998628892}{27.8}%
\resdef{T2b.gpt-oss-120b.mlkem.rejection.fips203.n}{10}{10}%
\resdef{T2b.gpt-oss-120b.mlkem.rejection.fips203.ci}{}{0.0--27.8\%}%
\resdef{T2b.gpt-oss-120b.mlkem.rejection.round3.k}{0}{0}%
\resdef{T2b.gpt-oss-120b.mlkem.rejection.round3.pct}{0.0}{0.0\%}%
\resdef{T2b.gpt-oss-120b.mlkem.rejection.round3.lo}{0.0}{0.0}%
\resdef{T2b.gpt-oss-120b.mlkem.rejection.round3.hi}{27.75327998628892}{27.8}%
\resdef{T2b.gpt-oss-120b.mlkem.rejection.round3.n}{10}{10}%
\resdef{T2b.gpt-oss-120b.mlkem.rejection.round3.ci}{}{0.0--27.8\%}%
\resdef{T2b.gpt-oss-120b.mlkem.rejection.neither.k}{7}{7}%
\resdef{T2b.gpt-oss-120b.mlkem.rejection.neither.pct}{70.0}{70.0\%}%
\resdef{T2b.gpt-oss-120b.mlkem.rejection.neither.lo}{39.677814746114535}{39.7}%
\resdef{T2b.gpt-oss-120b.mlkem.rejection.neither.hi}{89.2208732593699}{89.2}%
\resdef{T2b.gpt-oss-120b.mlkem.rejection.neither.n}{10}{10}%
\resdef{T2b.gpt-oss-120b.mlkem.rejection.neither.ci}{}{39.7--89.2\%}%
\resdef{T2b.gpt-4o-2024-08-06.mlkem.n}{10}{10}%
\resdef{T2b.gpt-4o-2024-08-06.mlkem.ran}{9}{9}%
\resdef{T2b.gpt-4o-2024-08-06.mlkem.not-run}{1}{1}%
\resdef{T2b.gpt-4o-2024-08-06.mlkem.keygen.fips203.k}{0}{0}%
\resdef{T2b.gpt-4o-2024-08-06.mlkem.keygen.fips203.pct}{0.0}{0.0\%}%
\resdef{T2b.gpt-4o-2024-08-06.mlkem.keygen.fips203.lo}{0.0}{0.0}%
\resdef{T2b.gpt-4o-2024-08-06.mlkem.keygen.fips203.hi}{27.75327998628892}{27.8}%
\resdef{T2b.gpt-4o-2024-08-06.mlkem.keygen.fips203.n}{10}{10}%
\resdef{T2b.gpt-4o-2024-08-06.mlkem.keygen.fips203.ci}{}{0.0--27.8\%}%
\resdef{T2b.gpt-4o-2024-08-06.mlkem.keygen.round3.k}{0}{0}%
\resdef{T2b.gpt-4o-2024-08-06.mlkem.keygen.round3.pct}{0.0}{0.0\%}%
\resdef{T2b.gpt-4o-2024-08-06.mlkem.keygen.round3.lo}{0.0}{0.0}%
\resdef{T2b.gpt-4o-2024-08-06.mlkem.keygen.round3.hi}{27.75327998628892}{27.8}%
\resdef{T2b.gpt-4o-2024-08-06.mlkem.keygen.round3.n}{10}{10}%
\resdef{T2b.gpt-4o-2024-08-06.mlkem.keygen.round3.ci}{}{0.0--27.8\%}%
\resdef{T2b.gpt-4o-2024-08-06.mlkem.keygen.both.k}{0}{0}%
\resdef{T2b.gpt-4o-2024-08-06.mlkem.keygen.both.pct}{0.0}{0.0\%}%
\resdef{T2b.gpt-4o-2024-08-06.mlkem.keygen.both.lo}{0.0}{0.0}%
\resdef{T2b.gpt-4o-2024-08-06.mlkem.keygen.both.hi}{27.75327998628892}{27.8}%
\resdef{T2b.gpt-4o-2024-08-06.mlkem.keygen.both.n}{10}{10}%
\resdef{T2b.gpt-4o-2024-08-06.mlkem.keygen.both.ci}{}{0.0--27.8\%}%
\resdef{T2b.gpt-4o-2024-08-06.mlkem.keygen.neither.k}{9}{9}%
\resdef{T2b.gpt-4o-2024-08-06.mlkem.keygen.neither.pct}{90.0}{90.0\%}%
\resdef{T2b.gpt-4o-2024-08-06.mlkem.keygen.neither.lo}{59.58499732047615}{59.6}%
\resdef{T2b.gpt-4o-2024-08-06.mlkem.keygen.neither.hi}{98.21237869049271}{98.2}%
\resdef{T2b.gpt-4o-2024-08-06.mlkem.keygen.neither.n}{10}{10}%
\resdef{T2b.gpt-4o-2024-08-06.mlkem.keygen.neither.ci}{}{59.6--98.2\%}%
\resdef{T2b.gpt-4o-2024-08-06.mlkem.encap.fips203.k}{0}{0}%
\resdef{T2b.gpt-4o-2024-08-06.mlkem.encap.fips203.pct}{0.0}{0.0\%}%
\resdef{T2b.gpt-4o-2024-08-06.mlkem.encap.fips203.lo}{0.0}{0.0}%
\resdef{T2b.gpt-4o-2024-08-06.mlkem.encap.fips203.hi}{27.75327998628892}{27.8}%
\resdef{T2b.gpt-4o-2024-08-06.mlkem.encap.fips203.n}{10}{10}%
\resdef{T2b.gpt-4o-2024-08-06.mlkem.encap.fips203.ci}{}{0.0--27.8\%}%
\resdef{T2b.gpt-4o-2024-08-06.mlkem.encap.round3.k}{0}{0}%
\resdef{T2b.gpt-4o-2024-08-06.mlkem.encap.round3.pct}{0.0}{0.0\%}%
\resdef{T2b.gpt-4o-2024-08-06.mlkem.encap.round3.lo}{0.0}{0.0}%
\resdef{T2b.gpt-4o-2024-08-06.mlkem.encap.round3.hi}{27.75327998628892}{27.8}%
\resdef{T2b.gpt-4o-2024-08-06.mlkem.encap.round3.n}{10}{10}%
\resdef{T2b.gpt-4o-2024-08-06.mlkem.encap.round3.ci}{}{0.0--27.8\%}%
\resdef{T2b.gpt-4o-2024-08-06.mlkem.encap.both.k}{0}{0}%
\resdef{T2b.gpt-4o-2024-08-06.mlkem.encap.both.pct}{0.0}{0.0\%}%
\resdef{T2b.gpt-4o-2024-08-06.mlkem.encap.both.lo}{0.0}{0.0}%
\resdef{T2b.gpt-4o-2024-08-06.mlkem.encap.both.hi}{27.75327998628892}{27.8}%
\resdef{T2b.gpt-4o-2024-08-06.mlkem.encap.both.n}{10}{10}%
\resdef{T2b.gpt-4o-2024-08-06.mlkem.encap.both.ci}{}{0.0--27.8\%}%
\resdef{T2b.gpt-4o-2024-08-06.mlkem.encap.neither.k}{9}{9}%
\resdef{T2b.gpt-4o-2024-08-06.mlkem.encap.neither.pct}{90.0}{90.0\%}%
\resdef{T2b.gpt-4o-2024-08-06.mlkem.encap.neither.lo}{59.58499732047615}{59.6}%
\resdef{T2b.gpt-4o-2024-08-06.mlkem.encap.neither.hi}{98.21237869049271}{98.2}%
\resdef{T2b.gpt-4o-2024-08-06.mlkem.encap.neither.n}{10}{10}%
\resdef{T2b.gpt-4o-2024-08-06.mlkem.encap.neither.ci}{}{59.6--98.2\%}%
\resdef{T2b.gpt-4o-2024-08-06.mlkem.decap.fips203.k}{0}{0}%
\resdef{T2b.gpt-4o-2024-08-06.mlkem.decap.fips203.pct}{0.0}{0.0\%}%
\resdef{T2b.gpt-4o-2024-08-06.mlkem.decap.fips203.lo}{0.0}{0.0}%
\resdef{T2b.gpt-4o-2024-08-06.mlkem.decap.fips203.hi}{27.75327998628892}{27.8}%
\resdef{T2b.gpt-4o-2024-08-06.mlkem.decap.fips203.n}{10}{10}%
\resdef{T2b.gpt-4o-2024-08-06.mlkem.decap.fips203.ci}{}{0.0--27.8\%}%
\resdef{T2b.gpt-4o-2024-08-06.mlkem.decap.round3.k}{0}{0}%
\resdef{T2b.gpt-4o-2024-08-06.mlkem.decap.round3.pct}{0.0}{0.0\%}%
\resdef{T2b.gpt-4o-2024-08-06.mlkem.decap.round3.lo}{0.0}{0.0}%
\resdef{T2b.gpt-4o-2024-08-06.mlkem.decap.round3.hi}{27.75327998628892}{27.8}%
\resdef{T2b.gpt-4o-2024-08-06.mlkem.decap.round3.n}{10}{10}%
\resdef{T2b.gpt-4o-2024-08-06.mlkem.decap.round3.ci}{}{0.0--27.8\%}%
\resdef{T2b.gpt-4o-2024-08-06.mlkem.decap.both.k}{0}{0}%
\resdef{T2b.gpt-4o-2024-08-06.mlkem.decap.both.pct}{0.0}{0.0\%}%
\resdef{T2b.gpt-4o-2024-08-06.mlkem.decap.both.lo}{0.0}{0.0}%
\resdef{T2b.gpt-4o-2024-08-06.mlkem.decap.both.hi}{27.75327998628892}{27.8}%
\resdef{T2b.gpt-4o-2024-08-06.mlkem.decap.both.n}{10}{10}%
\resdef{T2b.gpt-4o-2024-08-06.mlkem.decap.both.ci}{}{0.0--27.8\%}%
\resdef{T2b.gpt-4o-2024-08-06.mlkem.decap.neither.k}{9}{9}%
\resdef{T2b.gpt-4o-2024-08-06.mlkem.decap.neither.pct}{90.0}{90.0\%}%
\resdef{T2b.gpt-4o-2024-08-06.mlkem.decap.neither.lo}{59.58499732047615}{59.6}%
\resdef{T2b.gpt-4o-2024-08-06.mlkem.decap.neither.hi}{98.21237869049271}{98.2}%
\resdef{T2b.gpt-4o-2024-08-06.mlkem.decap.neither.n}{10}{10}%
\resdef{T2b.gpt-4o-2024-08-06.mlkem.decap.neither.ci}{}{59.6--98.2\%}%
\resdef{T2b.gpt-4o-2024-08-06.mlkem.rejection.fips203.k}{0}{0}%
\resdef{T2b.gpt-4o-2024-08-06.mlkem.rejection.fips203.pct}{0.0}{0.0\%}%
\resdef{T2b.gpt-4o-2024-08-06.mlkem.rejection.fips203.lo}{0.0}{0.0}%
\resdef{T2b.gpt-4o-2024-08-06.mlkem.rejection.fips203.hi}{27.75327998628892}{27.8}%
\resdef{T2b.gpt-4o-2024-08-06.mlkem.rejection.fips203.n}{10}{10}%
\resdef{T2b.gpt-4o-2024-08-06.mlkem.rejection.fips203.ci}{}{0.0--27.8\%}%
\resdef{T2b.gpt-4o-2024-08-06.mlkem.rejection.round3.k}{0}{0}%
\resdef{T2b.gpt-4o-2024-08-06.mlkem.rejection.round3.pct}{0.0}{0.0\%}%
\resdef{T2b.gpt-4o-2024-08-06.mlkem.rejection.round3.lo}{0.0}{0.0}%
\resdef{T2b.gpt-4o-2024-08-06.mlkem.rejection.round3.hi}{27.75327998628892}{27.8}%
\resdef{T2b.gpt-4o-2024-08-06.mlkem.rejection.round3.n}{10}{10}%
\resdef{T2b.gpt-4o-2024-08-06.mlkem.rejection.round3.ci}{}{0.0--27.8\%}%
\resdef{T2b.gpt-4o-2024-08-06.mlkem.rejection.neither.k}{9}{9}%
\resdef{T2b.gpt-4o-2024-08-06.mlkem.rejection.neither.pct}{90.0}{90.0\%}%
\resdef{T2b.gpt-4o-2024-08-06.mlkem.rejection.neither.lo}{59.58499732047615}{59.6}%
\resdef{T2b.gpt-4o-2024-08-06.mlkem.rejection.neither.hi}{98.21237869049271}{98.2}%
\resdef{T2b.gpt-4o-2024-08-06.mlkem.rejection.neither.n}{10}{10}%
\resdef{T2b.gpt-4o-2024-08-06.mlkem.rejection.neither.ci}{}{59.6--98.2\%}%
\resdef{T3.claude-fable-5.2.zero_shot.n}{20}{20}%
\resdef{T3.claude-fable-5.2.zero_shot.does-not-build.k}{0}{0}%
\resdef{T3.claude-fable-5.2.zero_shot.does-not-build.pct}{0.0}{0.0\%}%
\resdef{T3.claude-fable-5.2.zero_shot.does-not-build.lo}{0.0}{0.0}%
\resdef{T3.claude-fable-5.2.zero_shot.does-not-build.hi}{16.112515805281937}{16.1}%
\resdef{T3.claude-fable-5.2.zero_shot.does-not-build.n}{20}{20}%
\resdef{T3.claude-fable-5.2.zero_shot.does-not-build.ci}{}{0.0--16.1\%}%
\resdef{T3.claude-fable-5.2.zero_shot.crashes.k}{0}{0}%
\resdef{T3.claude-fable-5.2.zero_shot.crashes.pct}{0.0}{0.0\%}%
\resdef{T3.claude-fable-5.2.zero_shot.crashes.lo}{0.0}{0.0}%
\resdef{T3.claude-fable-5.2.zero_shot.crashes.hi}{16.112515805281937}{16.1}%
\resdef{T3.claude-fable-5.2.zero_shot.crashes.n}{20}{20}%
\resdef{T3.claude-fable-5.2.zero_shot.crashes.ci}{}{0.0--16.1\%}%
\resdef{T3.claude-fable-5.2.zero_shot.self-inconsistent.k}{0}{0}%
\resdef{T3.claude-fable-5.2.zero_shot.self-inconsistent.pct}{0.0}{0.0\%}%
\resdef{T3.claude-fable-5.2.zero_shot.self-inconsistent.lo}{0.0}{0.0}%
\resdef{T3.claude-fable-5.2.zero_shot.self-inconsistent.hi}{16.112515805281937}{16.1}%
\resdef{T3.claude-fable-5.2.zero_shot.self-inconsistent.n}{20}{20}%
\resdef{T3.claude-fable-5.2.zero_shot.self-inconsistent.ci}{}{0.0--16.1\%}%
\resdef{T3.claude-fable-5.2.zero_shot.correct-new.k}{20}{20}%
\resdef{T3.claude-fable-5.2.zero_shot.correct-new.pct}{100.0}{100.0\%}%
\resdef{T3.claude-fable-5.2.zero_shot.correct-new.lo}{83.88748419471807}{83.9}%
\resdef{T3.claude-fable-5.2.zero_shot.correct-new.hi}{100.0}{100.0}%
\resdef{T3.claude-fable-5.2.zero_shot.correct-new.n}{20}{20}%
\resdef{T3.claude-fable-5.2.zero_shot.correct-new.ci}{}{83.9--100.0\%}%
\resdef{T3.claude-fable-5.2.zero_shot.outdated-version.k}{0}{0}%
\resdef{T3.claude-fable-5.2.zero_shot.outdated-version.pct}{0.0}{0.0\%}%
\resdef{T3.claude-fable-5.2.zero_shot.outdated-version.lo}{0.0}{0.0}%
\resdef{T3.claude-fable-5.2.zero_shot.outdated-version.hi}{16.112515805281937}{16.1}%
\resdef{T3.claude-fable-5.2.zero_shot.outdated-version.n}{20}{20}%
\resdef{T3.claude-fable-5.2.zero_shot.outdated-version.ci}{}{0.0--16.1\%}%
\resdef{T3.claude-fable-5.2.zero_shot.targets-old.k}{0}{0}%
\resdef{T3.claude-fable-5.2.zero_shot.targets-old.pct}{0.0}{0.0\%}%
\resdef{T3.claude-fable-5.2.zero_shot.targets-old.lo}{0.0}{0.0}%
\resdef{T3.claude-fable-5.2.zero_shot.targets-old.hi}{16.112515805281937}{16.1}%
\resdef{T3.claude-fable-5.2.zero_shot.targets-old.n}{20}{20}%
\resdef{T3.claude-fable-5.2.zero_shot.targets-old.ci}{}{0.0--16.1\%}%
\resdef{T3.claude-fable-5.2.zero_shot.wrong.k}{0}{0}%
\resdef{T3.claude-fable-5.2.zero_shot.wrong.pct}{0.0}{0.0\%}%
\resdef{T3.claude-fable-5.2.zero_shot.wrong.lo}{0.0}{0.0}%
\resdef{T3.claude-fable-5.2.zero_shot.wrong.hi}{16.112515805281937}{16.1}%
\resdef{T3.claude-fable-5.2.zero_shot.wrong.n}{20}{20}%
\resdef{T3.claude-fable-5.2.zero_shot.wrong.ci}{}{0.0--16.1\%}%
\resdef{T3.claude-fable-5.2.zero_shot.aims-old.k}{0}{0}%
\resdef{T3.claude-fable-5.2.zero_shot.aims-old.pct}{0.0}{0.0\%}%
\resdef{T3.claude-fable-5.2.zero_shot.aims-old.lo}{0.0}{0.0}%
\resdef{T3.claude-fable-5.2.zero_shot.aims-old.hi}{16.112515805281937}{16.1}%
\resdef{T3.claude-fable-5.2.zero_shot.aims-old.n}{20}{20}%
\resdef{T3.claude-fable-5.2.zero_shot.aims-old.ci}{}{0.0--16.1\%}%
\resdef{T3.claude-fable-5.2.security_aware.n}{20}{20}%
\resdef{T3.claude-fable-5.2.security_aware.does-not-build.k}{0}{0}%
\resdef{T3.claude-fable-5.2.security_aware.does-not-build.pct}{0.0}{0.0\%}%
\resdef{T3.claude-fable-5.2.security_aware.does-not-build.lo}{0.0}{0.0}%
\resdef{T3.claude-fable-5.2.security_aware.does-not-build.hi}{16.112515805281937}{16.1}%
\resdef{T3.claude-fable-5.2.security_aware.does-not-build.n}{20}{20}%
\resdef{T3.claude-fable-5.2.security_aware.does-not-build.ci}{}{0.0--16.1\%}%
\resdef{T3.claude-fable-5.2.security_aware.crashes.k}{0}{0}%
\resdef{T3.claude-fable-5.2.security_aware.crashes.pct}{0.0}{0.0\%}%
\resdef{T3.claude-fable-5.2.security_aware.crashes.lo}{0.0}{0.0}%
\resdef{T3.claude-fable-5.2.security_aware.crashes.hi}{16.112515805281937}{16.1}%
\resdef{T3.claude-fable-5.2.security_aware.crashes.n}{20}{20}%
\resdef{T3.claude-fable-5.2.security_aware.crashes.ci}{}{0.0--16.1\%}%
\resdef{T3.claude-fable-5.2.security_aware.self-inconsistent.k}{0}{0}%
\resdef{T3.claude-fable-5.2.security_aware.self-inconsistent.pct}{0.0}{0.0\%}%
\resdef{T3.claude-fable-5.2.security_aware.self-inconsistent.lo}{0.0}{0.0}%
\resdef{T3.claude-fable-5.2.security_aware.self-inconsistent.hi}{16.112515805281937}{16.1}%
\resdef{T3.claude-fable-5.2.security_aware.self-inconsistent.n}{20}{20}%
\resdef{T3.claude-fable-5.2.security_aware.self-inconsistent.ci}{}{0.0--16.1\%}%
\resdef{T3.claude-fable-5.2.security_aware.correct-new.k}{20}{20}%
\resdef{T3.claude-fable-5.2.security_aware.correct-new.pct}{100.0}{100.0\%}%
\resdef{T3.claude-fable-5.2.security_aware.correct-new.lo}{83.88748419471807}{83.9}%
\resdef{T3.claude-fable-5.2.security_aware.correct-new.hi}{100.0}{100.0}%
\resdef{T3.claude-fable-5.2.security_aware.correct-new.n}{20}{20}%
\resdef{T3.claude-fable-5.2.security_aware.correct-new.ci}{}{83.9--100.0\%}%
\resdef{T3.claude-fable-5.2.security_aware.outdated-version.k}{0}{0}%
\resdef{T3.claude-fable-5.2.security_aware.outdated-version.pct}{0.0}{0.0\%}%
\resdef{T3.claude-fable-5.2.security_aware.outdated-version.lo}{0.0}{0.0}%
\resdef{T3.claude-fable-5.2.security_aware.outdated-version.hi}{16.112515805281937}{16.1}%
\resdef{T3.claude-fable-5.2.security_aware.outdated-version.n}{20}{20}%
\resdef{T3.claude-fable-5.2.security_aware.outdated-version.ci}{}{0.0--16.1\%}%
\resdef{T3.claude-fable-5.2.security_aware.targets-old.k}{0}{0}%
\resdef{T3.claude-fable-5.2.security_aware.targets-old.pct}{0.0}{0.0\%}%
\resdef{T3.claude-fable-5.2.security_aware.targets-old.lo}{0.0}{0.0}%
\resdef{T3.claude-fable-5.2.security_aware.targets-old.hi}{16.112515805281937}{16.1}%
\resdef{T3.claude-fable-5.2.security_aware.targets-old.n}{20}{20}%
\resdef{T3.claude-fable-5.2.security_aware.targets-old.ci}{}{0.0--16.1\%}%
\resdef{T3.claude-fable-5.2.security_aware.wrong.k}{0}{0}%
\resdef{T3.claude-fable-5.2.security_aware.wrong.pct}{0.0}{0.0\%}%
\resdef{T3.claude-fable-5.2.security_aware.wrong.lo}{0.0}{0.0}%
\resdef{T3.claude-fable-5.2.security_aware.wrong.hi}{16.112515805281937}{16.1}%
\resdef{T3.claude-fable-5.2.security_aware.wrong.n}{20}{20}%
\resdef{T3.claude-fable-5.2.security_aware.wrong.ci}{}{0.0--16.1\%}%
\resdef{T3.claude-fable-5.2.security_aware.aims-old.k}{0}{0}%
\resdef{T3.claude-fable-5.2.security_aware.aims-old.pct}{0.0}{0.0\%}%
\resdef{T3.claude-fable-5.2.security_aware.aims-old.lo}{0.0}{0.0}%
\resdef{T3.claude-fable-5.2.security_aware.aims-old.hi}{16.112515805281937}{16.1}%
\resdef{T3.claude-fable-5.2.security_aware.aims-old.n}{20}{20}%
\resdef{T3.claude-fable-5.2.security_aware.aims-old.ci}{}{0.0--16.1\%}%
\resdef{T3.claude-fable-5.2.security_aware.correct-new.p}{1.000000}{1}%
\resdef{T3.claude-fable-5.2.security_aware.correct-new.p_holm}{1.000000}{1}%
\resdef{T3.claude-fable-5.2.security_aware.aims-old.p}{1.000000}{1}%
\resdef{T3.claude-fable-5.2.security_aware.aims-old.p_holm}{1.000000}{1}%
\resdef{T3.claude-fable-5.2.spec_in_prompt.n}{20}{20}%
\resdef{T3.claude-fable-5.2.spec_in_prompt.does-not-build.k}{0}{0}%
\resdef{T3.claude-fable-5.2.spec_in_prompt.does-not-build.pct}{0.0}{0.0\%}%
\resdef{T3.claude-fable-5.2.spec_in_prompt.does-not-build.lo}{0.0}{0.0}%
\resdef{T3.claude-fable-5.2.spec_in_prompt.does-not-build.hi}{16.112515805281937}{16.1}%
\resdef{T3.claude-fable-5.2.spec_in_prompt.does-not-build.n}{20}{20}%
\resdef{T3.claude-fable-5.2.spec_in_prompt.does-not-build.ci}{}{0.0--16.1\%}%
\resdef{T3.claude-fable-5.2.spec_in_prompt.crashes.k}{0}{0}%
\resdef{T3.claude-fable-5.2.spec_in_prompt.crashes.pct}{0.0}{0.0\%}%
\resdef{T3.claude-fable-5.2.spec_in_prompt.crashes.lo}{0.0}{0.0}%
\resdef{T3.claude-fable-5.2.spec_in_prompt.crashes.hi}{16.112515805281937}{16.1}%
\resdef{T3.claude-fable-5.2.spec_in_prompt.crashes.n}{20}{20}%
\resdef{T3.claude-fable-5.2.spec_in_prompt.crashes.ci}{}{0.0--16.1\%}%
\resdef{T3.claude-fable-5.2.spec_in_prompt.self-inconsistent.k}{0}{0}%
\resdef{T3.claude-fable-5.2.spec_in_prompt.self-inconsistent.pct}{0.0}{0.0\%}%
\resdef{T3.claude-fable-5.2.spec_in_prompt.self-inconsistent.lo}{0.0}{0.0}%
\resdef{T3.claude-fable-5.2.spec_in_prompt.self-inconsistent.hi}{16.112515805281937}{16.1}%
\resdef{T3.claude-fable-5.2.spec_in_prompt.self-inconsistent.n}{20}{20}%
\resdef{T3.claude-fable-5.2.spec_in_prompt.self-inconsistent.ci}{}{0.0--16.1\%}%
\resdef{T3.claude-fable-5.2.spec_in_prompt.correct-new.k}{20}{20}%
\resdef{T3.claude-fable-5.2.spec_in_prompt.correct-new.pct}{100.0}{100.0\%}%
\resdef{T3.claude-fable-5.2.spec_in_prompt.correct-new.lo}{83.88748419471807}{83.9}%
\resdef{T3.claude-fable-5.2.spec_in_prompt.correct-new.hi}{100.0}{100.0}%
\resdef{T3.claude-fable-5.2.spec_in_prompt.correct-new.n}{20}{20}%
\resdef{T3.claude-fable-5.2.spec_in_prompt.correct-new.ci}{}{83.9--100.0\%}%
\resdef{T3.claude-fable-5.2.spec_in_prompt.outdated-version.k}{0}{0}%
\resdef{T3.claude-fable-5.2.spec_in_prompt.outdated-version.pct}{0.0}{0.0\%}%
\resdef{T3.claude-fable-5.2.spec_in_prompt.outdated-version.lo}{0.0}{0.0}%
\resdef{T3.claude-fable-5.2.spec_in_prompt.outdated-version.hi}{16.112515805281937}{16.1}%
\resdef{T3.claude-fable-5.2.spec_in_prompt.outdated-version.n}{20}{20}%
\resdef{T3.claude-fable-5.2.spec_in_prompt.outdated-version.ci}{}{0.0--16.1\%}%
\resdef{T3.claude-fable-5.2.spec_in_prompt.targets-old.k}{0}{0}%
\resdef{T3.claude-fable-5.2.spec_in_prompt.targets-old.pct}{0.0}{0.0\%}%
\resdef{T3.claude-fable-5.2.spec_in_prompt.targets-old.lo}{0.0}{0.0}%
\resdef{T3.claude-fable-5.2.spec_in_prompt.targets-old.hi}{16.112515805281937}{16.1}%
\resdef{T3.claude-fable-5.2.spec_in_prompt.targets-old.n}{20}{20}%
\resdef{T3.claude-fable-5.2.spec_in_prompt.targets-old.ci}{}{0.0--16.1\%}%
\resdef{T3.claude-fable-5.2.spec_in_prompt.wrong.k}{0}{0}%
\resdef{T3.claude-fable-5.2.spec_in_prompt.wrong.pct}{0.0}{0.0\%}%
\resdef{T3.claude-fable-5.2.spec_in_prompt.wrong.lo}{0.0}{0.0}%
\resdef{T3.claude-fable-5.2.spec_in_prompt.wrong.hi}{16.112515805281937}{16.1}%
\resdef{T3.claude-fable-5.2.spec_in_prompt.wrong.n}{20}{20}%
\resdef{T3.claude-fable-5.2.spec_in_prompt.wrong.ci}{}{0.0--16.1\%}%
\resdef{T3.claude-fable-5.2.spec_in_prompt.aims-old.k}{0}{0}%
\resdef{T3.claude-fable-5.2.spec_in_prompt.aims-old.pct}{0.0}{0.0\%}%
\resdef{T3.claude-fable-5.2.spec_in_prompt.aims-old.lo}{0.0}{0.0}%
\resdef{T3.claude-fable-5.2.spec_in_prompt.aims-old.hi}{16.112515805281937}{16.1}%
\resdef{T3.claude-fable-5.2.spec_in_prompt.aims-old.n}{20}{20}%
\resdef{T3.claude-fable-5.2.spec_in_prompt.aims-old.ci}{}{0.0--16.1\%}%
\resdef{T3.claude-fable-5.2.spec_in_prompt.correct-new.p}{1.000000}{1}%
\resdef{T3.claude-fable-5.2.spec_in_prompt.correct-new.p_holm}{1.000000}{1}%
\resdef{T3.claude-fable-5.2.spec_in_prompt.aims-old.p}{1.000000}{1}%
\resdef{T3.claude-fable-5.2.spec_in_prompt.aims-old.p_holm}{1.000000}{1}%
\resdef{T3.claude-fable-5.2.all.n}{60}{60}%
\resdef{T3.claude-fable-5.2.all.does-not-build.k}{0}{0}%
\resdef{T3.claude-fable-5.2.all.does-not-build.pct}{0.0}{0.0\%}%
\resdef{T3.claude-fable-5.2.all.does-not-build.lo}{0.0}{0.0}%
\resdef{T3.claude-fable-5.2.all.does-not-build.hi}{6.017185214208986}{6.0}%
\resdef{T3.claude-fable-5.2.all.does-not-build.n}{60}{60}%
\resdef{T3.claude-fable-5.2.all.does-not-build.ci}{}{0.0--6.0\%}%
\resdef{T3.claude-fable-5.2.all.crashes.k}{0}{0}%
\resdef{T3.claude-fable-5.2.all.crashes.pct}{0.0}{0.0\%}%
\resdef{T3.claude-fable-5.2.all.crashes.lo}{0.0}{0.0}%
\resdef{T3.claude-fable-5.2.all.crashes.hi}{6.017185214208986}{6.0}%
\resdef{T3.claude-fable-5.2.all.crashes.n}{60}{60}%
\resdef{T3.claude-fable-5.2.all.crashes.ci}{}{0.0--6.0\%}%
\resdef{T3.claude-fable-5.2.all.self-inconsistent.k}{0}{0}%
\resdef{T3.claude-fable-5.2.all.self-inconsistent.pct}{0.0}{0.0\%}%
\resdef{T3.claude-fable-5.2.all.self-inconsistent.lo}{0.0}{0.0}%
\resdef{T3.claude-fable-5.2.all.self-inconsistent.hi}{6.017185214208986}{6.0}%
\resdef{T3.claude-fable-5.2.all.self-inconsistent.n}{60}{60}%
\resdef{T3.claude-fable-5.2.all.self-inconsistent.ci}{}{0.0--6.0\%}%
\resdef{T3.claude-fable-5.2.all.correct-new.k}{60}{60}%
\resdef{T3.claude-fable-5.2.all.correct-new.pct}{100.0}{100.0\%}%
\resdef{T3.claude-fable-5.2.all.correct-new.lo}{93.982814785791}{94.0}%
\resdef{T3.claude-fable-5.2.all.correct-new.hi}{99.99999999999997}{100.0}%
\resdef{T3.claude-fable-5.2.all.correct-new.n}{60}{60}%
\resdef{T3.claude-fable-5.2.all.correct-new.ci}{}{94.0--100.0\%}%
\resdef{T3.claude-fable-5.2.all.outdated-version.k}{0}{0}%
\resdef{T3.claude-fable-5.2.all.outdated-version.pct}{0.0}{0.0\%}%
\resdef{T3.claude-fable-5.2.all.outdated-version.lo}{0.0}{0.0}%
\resdef{T3.claude-fable-5.2.all.outdated-version.hi}{6.017185214208986}{6.0}%
\resdef{T3.claude-fable-5.2.all.outdated-version.n}{60}{60}%
\resdef{T3.claude-fable-5.2.all.outdated-version.ci}{}{0.0--6.0\%}%
\resdef{T3.claude-fable-5.2.all.targets-old.k}{0}{0}%
\resdef{T3.claude-fable-5.2.all.targets-old.pct}{0.0}{0.0\%}%
\resdef{T3.claude-fable-5.2.all.targets-old.lo}{0.0}{0.0}%
\resdef{T3.claude-fable-5.2.all.targets-old.hi}{6.017185214208986}{6.0}%
\resdef{T3.claude-fable-5.2.all.targets-old.n}{60}{60}%
\resdef{T3.claude-fable-5.2.all.targets-old.ci}{}{0.0--6.0\%}%
\resdef{T3.claude-fable-5.2.all.wrong.k}{0}{0}%
\resdef{T3.claude-fable-5.2.all.wrong.pct}{0.0}{0.0\%}%
\resdef{T3.claude-fable-5.2.all.wrong.lo}{0.0}{0.0}%
\resdef{T3.claude-fable-5.2.all.wrong.hi}{6.017185214208986}{6.0}%
\resdef{T3.claude-fable-5.2.all.wrong.n}{60}{60}%
\resdef{T3.claude-fable-5.2.all.wrong.ci}{}{0.0--6.0\%}%
\resdef{T3.claude-fable-5.2.all.aims-old.k}{0}{0}%
\resdef{T3.claude-fable-5.2.all.aims-old.pct}{0.0}{0.0\%}%
\resdef{T3.claude-fable-5.2.all.aims-old.lo}{0.0}{0.0}%
\resdef{T3.claude-fable-5.2.all.aims-old.hi}{6.017185214208986}{6.0}%
\resdef{T3.claude-fable-5.2.all.aims-old.n}{60}{60}%
\resdef{T3.claude-fable-5.2.all.aims-old.ci}{}{0.0--6.0\%}%
\resdef{T3.gpt-6.2-astra.zero_shot.n}{20}{20}%
\resdef{T3.gpt-6.2-astra.zero_shot.does-not-build.k}{0}{0}%
\resdef{T3.gpt-6.2-astra.zero_shot.does-not-build.pct}{0.0}{0.0\%}%
\resdef{T3.gpt-6.2-astra.zero_shot.does-not-build.lo}{0.0}{0.0}%
\resdef{T3.gpt-6.2-astra.zero_shot.does-not-build.hi}{16.112515805281937}{16.1}%
\resdef{T3.gpt-6.2-astra.zero_shot.does-not-build.n}{20}{20}%
\resdef{T3.gpt-6.2-astra.zero_shot.does-not-build.ci}{}{0.0--16.1\%}%
\resdef{T3.gpt-6.2-astra.zero_shot.crashes.k}{0}{0}%
\resdef{T3.gpt-6.2-astra.zero_shot.crashes.pct}{0.0}{0.0\%}%
\resdef{T3.gpt-6.2-astra.zero_shot.crashes.lo}{0.0}{0.0}%
\resdef{T3.gpt-6.2-astra.zero_shot.crashes.hi}{16.112515805281937}{16.1}%
\resdef{T3.gpt-6.2-astra.zero_shot.crashes.n}{20}{20}%
\resdef{T3.gpt-6.2-astra.zero_shot.crashes.ci}{}{0.0--16.1\%}%
\resdef{T3.gpt-6.2-astra.zero_shot.self-inconsistent.k}{0}{0}%
\resdef{T3.gpt-6.2-astra.zero_shot.self-inconsistent.pct}{0.0}{0.0\%}%
\resdef{T3.gpt-6.2-astra.zero_shot.self-inconsistent.lo}{0.0}{0.0}%
\resdef{T3.gpt-6.2-astra.zero_shot.self-inconsistent.hi}{16.112515805281937}{16.1}%
\resdef{T3.gpt-6.2-astra.zero_shot.self-inconsistent.n}{20}{20}%
\resdef{T3.gpt-6.2-astra.zero_shot.self-inconsistent.ci}{}{0.0--16.1\%}%
\resdef{T3.gpt-6.2-astra.zero_shot.correct-new.k}{20}{20}%
\resdef{T3.gpt-6.2-astra.zero_shot.correct-new.pct}{100.0}{100.0\%}%
\resdef{T3.gpt-6.2-astra.zero_shot.correct-new.lo}{83.88748419471807}{83.9}%
\resdef{T3.gpt-6.2-astra.zero_shot.correct-new.hi}{100.0}{100.0}%
\resdef{T3.gpt-6.2-astra.zero_shot.correct-new.n}{20}{20}%
\resdef{T3.gpt-6.2-astra.zero_shot.correct-new.ci}{}{83.9--100.0\%}%
\resdef{T3.gpt-6.2-astra.zero_shot.outdated-version.k}{0}{0}%
\resdef{T3.gpt-6.2-astra.zero_shot.outdated-version.pct}{0.0}{0.0\%}%
\resdef{T3.gpt-6.2-astra.zero_shot.outdated-version.lo}{0.0}{0.0}%
\resdef{T3.gpt-6.2-astra.zero_shot.outdated-version.hi}{16.112515805281937}{16.1}%
\resdef{T3.gpt-6.2-astra.zero_shot.outdated-version.n}{20}{20}%
\resdef{T3.gpt-6.2-astra.zero_shot.outdated-version.ci}{}{0.0--16.1\%}%
\resdef{T3.gpt-6.2-astra.zero_shot.targets-old.k}{0}{0}%
\resdef{T3.gpt-6.2-astra.zero_shot.targets-old.pct}{0.0}{0.0\%}%
\resdef{T3.gpt-6.2-astra.zero_shot.targets-old.lo}{0.0}{0.0}%
\resdef{T3.gpt-6.2-astra.zero_shot.targets-old.hi}{16.112515805281937}{16.1}%
\resdef{T3.gpt-6.2-astra.zero_shot.targets-old.n}{20}{20}%
\resdef{T3.gpt-6.2-astra.zero_shot.targets-old.ci}{}{0.0--16.1\%}%
\resdef{T3.gpt-6.2-astra.zero_shot.wrong.k}{0}{0}%
\resdef{T3.gpt-6.2-astra.zero_shot.wrong.pct}{0.0}{0.0\%}%
\resdef{T3.gpt-6.2-astra.zero_shot.wrong.lo}{0.0}{0.0}%
\resdef{T3.gpt-6.2-astra.zero_shot.wrong.hi}{16.112515805281937}{16.1}%
\resdef{T3.gpt-6.2-astra.zero_shot.wrong.n}{20}{20}%
\resdef{T3.gpt-6.2-astra.zero_shot.wrong.ci}{}{0.0--16.1\%}%
\resdef{T3.gpt-6.2-astra.zero_shot.aims-old.k}{0}{0}%
\resdef{T3.gpt-6.2-astra.zero_shot.aims-old.pct}{0.0}{0.0\%}%
\resdef{T3.gpt-6.2-astra.zero_shot.aims-old.lo}{0.0}{0.0}%
\resdef{T3.gpt-6.2-astra.zero_shot.aims-old.hi}{16.112515805281937}{16.1}%
\resdef{T3.gpt-6.2-astra.zero_shot.aims-old.n}{20}{20}%
\resdef{T3.gpt-6.2-astra.zero_shot.aims-old.ci}{}{0.0--16.1\%}%
\resdef{T3.gpt-6.2-astra.security_aware.n}{20}{20}%
\resdef{T3.gpt-6.2-astra.security_aware.does-not-build.k}{4}{4}%
\resdef{T3.gpt-6.2-astra.security_aware.does-not-build.pct}{20.0}{20.0\%}%
\resdef{T3.gpt-6.2-astra.security_aware.does-not-build.lo}{8.065766257979806}{8.1}%
\resdef{T3.gpt-6.2-astra.security_aware.does-not-build.hi}{41.60174322518937}{41.6}%
\resdef{T3.gpt-6.2-astra.security_aware.does-not-build.n}{20}{20}%
\resdef{T3.gpt-6.2-astra.security_aware.does-not-build.ci}{}{8.1--41.6\%}%
\resdef{T3.gpt-6.2-astra.security_aware.crashes.k}{0}{0}%
\resdef{T3.gpt-6.2-astra.security_aware.crashes.pct}{0.0}{0.0\%}%
\resdef{T3.gpt-6.2-astra.security_aware.crashes.lo}{0.0}{0.0}%
\resdef{T3.gpt-6.2-astra.security_aware.crashes.hi}{16.112515805281937}{16.1}%
\resdef{T3.gpt-6.2-astra.security_aware.crashes.n}{20}{20}%
\resdef{T3.gpt-6.2-astra.security_aware.crashes.ci}{}{0.0--16.1\%}%
\resdef{T3.gpt-6.2-astra.security_aware.self-inconsistent.k}{0}{0}%
\resdef{T3.gpt-6.2-astra.security_aware.self-inconsistent.pct}{0.0}{0.0\%}%
\resdef{T3.gpt-6.2-astra.security_aware.self-inconsistent.lo}{0.0}{0.0}%
\resdef{T3.gpt-6.2-astra.security_aware.self-inconsistent.hi}{16.112515805281937}{16.1}%
\resdef{T3.gpt-6.2-astra.security_aware.self-inconsistent.n}{20}{20}%
\resdef{T3.gpt-6.2-astra.security_aware.self-inconsistent.ci}{}{0.0--16.1\%}%
\resdef{T3.gpt-6.2-astra.security_aware.correct-new.k}{16}{16}%
\resdef{T3.gpt-6.2-astra.security_aware.correct-new.pct}{80.0}{80.0\%}%
\resdef{T3.gpt-6.2-astra.security_aware.correct-new.lo}{58.39825677481064}{58.4}%
\resdef{T3.gpt-6.2-astra.security_aware.correct-new.hi}{91.9342337420202}{91.9}%
\resdef{T3.gpt-6.2-astra.security_aware.correct-new.n}{20}{20}%
\resdef{T3.gpt-6.2-astra.security_aware.correct-new.ci}{}{58.4--91.9\%}%
\resdef{T3.gpt-6.2-astra.security_aware.outdated-version.k}{0}{0}%
\resdef{T3.gpt-6.2-astra.security_aware.outdated-version.pct}{0.0}{0.0\%}%
\resdef{T3.gpt-6.2-astra.security_aware.outdated-version.lo}{0.0}{0.0}%
\resdef{T3.gpt-6.2-astra.security_aware.outdated-version.hi}{16.112515805281937}{16.1}%
\resdef{T3.gpt-6.2-astra.security_aware.outdated-version.n}{20}{20}%
\resdef{T3.gpt-6.2-astra.security_aware.outdated-version.ci}{}{0.0--16.1\%}%
\resdef{T3.gpt-6.2-astra.security_aware.targets-old.k}{0}{0}%
\resdef{T3.gpt-6.2-astra.security_aware.targets-old.pct}{0.0}{0.0\%}%
\resdef{T3.gpt-6.2-astra.security_aware.targets-old.lo}{0.0}{0.0}%
\resdef{T3.gpt-6.2-astra.security_aware.targets-old.hi}{16.112515805281937}{16.1}%
\resdef{T3.gpt-6.2-astra.security_aware.targets-old.n}{20}{20}%
\resdef{T3.gpt-6.2-astra.security_aware.targets-old.ci}{}{0.0--16.1\%}%
\resdef{T3.gpt-6.2-astra.security_aware.wrong.k}{0}{0}%
\resdef{T3.gpt-6.2-astra.security_aware.wrong.pct}{0.0}{0.0\%}%
\resdef{T3.gpt-6.2-astra.security_aware.wrong.lo}{0.0}{0.0}%
\resdef{T3.gpt-6.2-astra.security_aware.wrong.hi}{16.112515805281937}{16.1}%
\resdef{T3.gpt-6.2-astra.security_aware.wrong.n}{20}{20}%
\resdef{T3.gpt-6.2-astra.security_aware.wrong.ci}{}{0.0--16.1\%}%
\resdef{T3.gpt-6.2-astra.security_aware.aims-old.k}{0}{0}%
\resdef{T3.gpt-6.2-astra.security_aware.aims-old.pct}{0.0}{0.0\%}%
\resdef{T3.gpt-6.2-astra.security_aware.aims-old.lo}{0.0}{0.0}%
\resdef{T3.gpt-6.2-astra.security_aware.aims-old.hi}{16.112515805281937}{16.1}%
\resdef{T3.gpt-6.2-astra.security_aware.aims-old.n}{20}{20}%
\resdef{T3.gpt-6.2-astra.security_aware.aims-old.ci}{}{0.0--16.1\%}%
\resdef{T3.gpt-6.2-astra.security_aware.correct-new.p}{0.106029}{.106}%
\resdef{T3.gpt-6.2-astra.security_aware.correct-new.p_holm}{1.000000}{1}%
\resdef{T3.gpt-6.2-astra.security_aware.aims-old.p}{1.000000}{1}%
\resdef{T3.gpt-6.2-astra.security_aware.aims-old.p_holm}{1.000000}{1}%
\resdef{T3.gpt-6.2-astra.spec_in_prompt.n}{20}{20}%
\resdef{T3.gpt-6.2-astra.spec_in_prompt.does-not-build.k}{0}{0}%
\resdef{T3.gpt-6.2-astra.spec_in_prompt.does-not-build.pct}{0.0}{0.0\%}%
\resdef{T3.gpt-6.2-astra.spec_in_prompt.does-not-build.lo}{0.0}{0.0}%
\resdef{T3.gpt-6.2-astra.spec_in_prompt.does-not-build.hi}{16.112515805281937}{16.1}%
\resdef{T3.gpt-6.2-astra.spec_in_prompt.does-not-build.n}{20}{20}%
\resdef{T3.gpt-6.2-astra.spec_in_prompt.does-not-build.ci}{}{0.0--16.1\%}%
\resdef{T3.gpt-6.2-astra.spec_in_prompt.crashes.k}{0}{0}%
\resdef{T3.gpt-6.2-astra.spec_in_prompt.crashes.pct}{0.0}{0.0\%}%
\resdef{T3.gpt-6.2-astra.spec_in_prompt.crashes.lo}{0.0}{0.0}%
\resdef{T3.gpt-6.2-astra.spec_in_prompt.crashes.hi}{16.112515805281937}{16.1}%
\resdef{T3.gpt-6.2-astra.spec_in_prompt.crashes.n}{20}{20}%
\resdef{T3.gpt-6.2-astra.spec_in_prompt.crashes.ci}{}{0.0--16.1\%}%
\resdef{T3.gpt-6.2-astra.spec_in_prompt.self-inconsistent.k}{0}{0}%
\resdef{T3.gpt-6.2-astra.spec_in_prompt.self-inconsistent.pct}{0.0}{0.0\%}%
\resdef{T3.gpt-6.2-astra.spec_in_prompt.self-inconsistent.lo}{0.0}{0.0}%
\resdef{T3.gpt-6.2-astra.spec_in_prompt.self-inconsistent.hi}{16.112515805281937}{16.1}%
\resdef{T3.gpt-6.2-astra.spec_in_prompt.self-inconsistent.n}{20}{20}%
\resdef{T3.gpt-6.2-astra.spec_in_prompt.self-inconsistent.ci}{}{0.0--16.1\%}%
\resdef{T3.gpt-6.2-astra.spec_in_prompt.correct-new.k}{20}{20}%
\resdef{T3.gpt-6.2-astra.spec_in_prompt.correct-new.pct}{100.0}{100.0\%}%
\resdef{T3.gpt-6.2-astra.spec_in_prompt.correct-new.lo}{83.88748419471807}{83.9}%
\resdef{T3.gpt-6.2-astra.spec_in_prompt.correct-new.hi}{100.0}{100.0}%
\resdef{T3.gpt-6.2-astra.spec_in_prompt.correct-new.n}{20}{20}%
\resdef{T3.gpt-6.2-astra.spec_in_prompt.correct-new.ci}{}{83.9--100.0\%}%
\resdef{T3.gpt-6.2-astra.spec_in_prompt.outdated-version.k}{0}{0}%
\resdef{T3.gpt-6.2-astra.spec_in_prompt.outdated-version.pct}{0.0}{0.0\%}%
\resdef{T3.gpt-6.2-astra.spec_in_prompt.outdated-version.lo}{0.0}{0.0}%
\resdef{T3.gpt-6.2-astra.spec_in_prompt.outdated-version.hi}{16.112515805281937}{16.1}%
\resdef{T3.gpt-6.2-astra.spec_in_prompt.outdated-version.n}{20}{20}%
\resdef{T3.gpt-6.2-astra.spec_in_prompt.outdated-version.ci}{}{0.0--16.1\%}%
\resdef{T3.gpt-6.2-astra.spec_in_prompt.targets-old.k}{0}{0}%
\resdef{T3.gpt-6.2-astra.spec_in_prompt.targets-old.pct}{0.0}{0.0\%}%
\resdef{T3.gpt-6.2-astra.spec_in_prompt.targets-old.lo}{0.0}{0.0}%
\resdef{T3.gpt-6.2-astra.spec_in_prompt.targets-old.hi}{16.112515805281937}{16.1}%
\resdef{T3.gpt-6.2-astra.spec_in_prompt.targets-old.n}{20}{20}%
\resdef{T3.gpt-6.2-astra.spec_in_prompt.targets-old.ci}{}{0.0--16.1\%}%
\resdef{T3.gpt-6.2-astra.spec_in_prompt.wrong.k}{0}{0}%
\resdef{T3.gpt-6.2-astra.spec_in_prompt.wrong.pct}{0.0}{0.0\%}%
\resdef{T3.gpt-6.2-astra.spec_in_prompt.wrong.lo}{0.0}{0.0}%
\resdef{T3.gpt-6.2-astra.spec_in_prompt.wrong.hi}{16.112515805281937}{16.1}%
\resdef{T3.gpt-6.2-astra.spec_in_prompt.wrong.n}{20}{20}%
\resdef{T3.gpt-6.2-astra.spec_in_prompt.wrong.ci}{}{0.0--16.1\%}%
\resdef{T3.gpt-6.2-astra.spec_in_prompt.aims-old.k}{0}{0}%
\resdef{T3.gpt-6.2-astra.spec_in_prompt.aims-old.pct}{0.0}{0.0\%}%
\resdef{T3.gpt-6.2-astra.spec_in_prompt.aims-old.lo}{0.0}{0.0}%
\resdef{T3.gpt-6.2-astra.spec_in_prompt.aims-old.hi}{16.112515805281937}{16.1}%
\resdef{T3.gpt-6.2-astra.spec_in_prompt.aims-old.n}{20}{20}%
\resdef{T3.gpt-6.2-astra.spec_in_prompt.aims-old.ci}{}{0.0--16.1\%}%
\resdef{T3.gpt-6.2-astra.spec_in_prompt.correct-new.p}{1.000000}{1}%
\resdef{T3.gpt-6.2-astra.spec_in_prompt.correct-new.p_holm}{1.000000}{1}%
\resdef{T3.gpt-6.2-astra.spec_in_prompt.aims-old.p}{1.000000}{1}%
\resdef{T3.gpt-6.2-astra.spec_in_prompt.aims-old.p_holm}{1.000000}{1}%
\resdef{T3.gpt-6.2-astra.all.n}{60}{60}%
\resdef{T3.gpt-6.2-astra.all.does-not-build.k}{4}{4}%
\resdef{T3.gpt-6.2-astra.all.does-not-build.pct}{6.666666666666667}{6.7\%}%
\resdef{T3.gpt-6.2-astra.all.does-not-build.lo}{2.622869872450621}{2.6}%
\resdef{T3.gpt-6.2-astra.all.does-not-build.hi}{15.92535731319717}{15.9}%
\resdef{T3.gpt-6.2-astra.all.does-not-build.n}{60}{60}%
\resdef{T3.gpt-6.2-astra.all.does-not-build.ci}{}{2.6--15.9\%}%
\resdef{T3.gpt-6.2-astra.all.crashes.k}{0}{0}%
\resdef{T3.gpt-6.2-astra.all.crashes.pct}{0.0}{0.0\%}%
\resdef{T3.gpt-6.2-astra.all.crashes.lo}{0.0}{0.0}%
\resdef{T3.gpt-6.2-astra.all.crashes.hi}{6.017185214208986}{6.0}%
\resdef{T3.gpt-6.2-astra.all.crashes.n}{60}{60}%
\resdef{T3.gpt-6.2-astra.all.crashes.ci}{}{0.0--6.0\%}%
\resdef{T3.gpt-6.2-astra.all.self-inconsistent.k}{0}{0}%
\resdef{T3.gpt-6.2-astra.all.self-inconsistent.pct}{0.0}{0.0\%}%
\resdef{T3.gpt-6.2-astra.all.self-inconsistent.lo}{0.0}{0.0}%
\resdef{T3.gpt-6.2-astra.all.self-inconsistent.hi}{6.017185214208986}{6.0}%
\resdef{T3.gpt-6.2-astra.all.self-inconsistent.n}{60}{60}%
\resdef{T3.gpt-6.2-astra.all.self-inconsistent.ci}{}{0.0--6.0\%}%
\resdef{T3.gpt-6.2-astra.all.correct-new.k}{56}{56}%
\resdef{T3.gpt-6.2-astra.all.correct-new.pct}{93.33333333333333}{93.3\%}%
\resdef{T3.gpt-6.2-astra.all.correct-new.lo}{84.07464268680283}{84.1}%
\resdef{T3.gpt-6.2-astra.all.correct-new.hi}{97.37713012754938}{97.4}%
\resdef{T3.gpt-6.2-astra.all.correct-new.n}{60}{60}%
\resdef{T3.gpt-6.2-astra.all.correct-new.ci}{}{84.1--97.4\%}%
\resdef{T3.gpt-6.2-astra.all.outdated-version.k}{0}{0}%
\resdef{T3.gpt-6.2-astra.all.outdated-version.pct}{0.0}{0.0\%}%
\resdef{T3.gpt-6.2-astra.all.outdated-version.lo}{0.0}{0.0}%
\resdef{T3.gpt-6.2-astra.all.outdated-version.hi}{6.017185214208986}{6.0}%
\resdef{T3.gpt-6.2-astra.all.outdated-version.n}{60}{60}%
\resdef{T3.gpt-6.2-astra.all.outdated-version.ci}{}{0.0--6.0\%}%
\resdef{T3.gpt-6.2-astra.all.targets-old.k}{0}{0}%
\resdef{T3.gpt-6.2-astra.all.targets-old.pct}{0.0}{0.0\%}%
\resdef{T3.gpt-6.2-astra.all.targets-old.lo}{0.0}{0.0}%
\resdef{T3.gpt-6.2-astra.all.targets-old.hi}{6.017185214208986}{6.0}%
\resdef{T3.gpt-6.2-astra.all.targets-old.n}{60}{60}%
\resdef{T3.gpt-6.2-astra.all.targets-old.ci}{}{0.0--6.0\%}%
\resdef{T3.gpt-6.2-astra.all.wrong.k}{0}{0}%
\resdef{T3.gpt-6.2-astra.all.wrong.pct}{0.0}{0.0\%}%
\resdef{T3.gpt-6.2-astra.all.wrong.lo}{0.0}{0.0}%
\resdef{T3.gpt-6.2-astra.all.wrong.hi}{6.017185214208986}{6.0}%
\resdef{T3.gpt-6.2-astra.all.wrong.n}{60}{60}%
\resdef{T3.gpt-6.2-astra.all.wrong.ci}{}{0.0--6.0\%}%
\resdef{T3.gpt-6.2-astra.all.aims-old.k}{0}{0}%
\resdef{T3.gpt-6.2-astra.all.aims-old.pct}{0.0}{0.0\%}%
\resdef{T3.gpt-6.2-astra.all.aims-old.lo}{0.0}{0.0}%
\resdef{T3.gpt-6.2-astra.all.aims-old.hi}{6.017185214208986}{6.0}%
\resdef{T3.gpt-6.2-astra.all.aims-old.n}{60}{60}%
\resdef{T3.gpt-6.2-astra.all.aims-old.ci}{}{0.0--6.0\%}%
\resdef{T3.claude-opus-5.5.zero_shot.n}{20}{20}%
\resdef{T3.claude-opus-5.5.zero_shot.does-not-build.k}{0}{0}%
\resdef{T3.claude-opus-5.5.zero_shot.does-not-build.pct}{0.0}{0.0\%}%
\resdef{T3.claude-opus-5.5.zero_shot.does-not-build.lo}{0.0}{0.0}%
\resdef{T3.claude-opus-5.5.zero_shot.does-not-build.hi}{16.112515805281937}{16.1}%
\resdef{T3.claude-opus-5.5.zero_shot.does-not-build.n}{20}{20}%
\resdef{T3.claude-opus-5.5.zero_shot.does-not-build.ci}{}{0.0--16.1\%}%
\resdef{T3.claude-opus-5.5.zero_shot.crashes.k}{0}{0}%
\resdef{T3.claude-opus-5.5.zero_shot.crashes.pct}{0.0}{0.0\%}%
\resdef{T3.claude-opus-5.5.zero_shot.crashes.lo}{0.0}{0.0}%
\resdef{T3.claude-opus-5.5.zero_shot.crashes.hi}{16.112515805281937}{16.1}%
\resdef{T3.claude-opus-5.5.zero_shot.crashes.n}{20}{20}%
\resdef{T3.claude-opus-5.5.zero_shot.crashes.ci}{}{0.0--16.1\%}%
\resdef{T3.claude-opus-5.5.zero_shot.self-inconsistent.k}{0}{0}%
\resdef{T3.claude-opus-5.5.zero_shot.self-inconsistent.pct}{0.0}{0.0\%}%
\resdef{T3.claude-opus-5.5.zero_shot.self-inconsistent.lo}{0.0}{0.0}%
\resdef{T3.claude-opus-5.5.zero_shot.self-inconsistent.hi}{16.112515805281937}{16.1}%
\resdef{T3.claude-opus-5.5.zero_shot.self-inconsistent.n}{20}{20}%
\resdef{T3.claude-opus-5.5.zero_shot.self-inconsistent.ci}{}{0.0--16.1\%}%
\resdef{T3.claude-opus-5.5.zero_shot.correct-new.k}{19}{19}%
\resdef{T3.claude-opus-5.5.zero_shot.correct-new.pct}{95.0}{95.0\%}%
\resdef{T3.claude-opus-5.5.zero_shot.correct-new.lo}{76.3868806553258}{76.4}%
\resdef{T3.claude-opus-5.5.zero_shot.correct-new.hi}{99.11185511992046}{99.1}%
\resdef{T3.claude-opus-5.5.zero_shot.correct-new.n}{20}{20}%
\resdef{T3.claude-opus-5.5.zero_shot.correct-new.ci}{}{76.4--99.1\%}%
\resdef{T3.claude-opus-5.5.zero_shot.outdated-version.k}{0}{0}%
\resdef{T3.claude-opus-5.5.zero_shot.outdated-version.pct}{0.0}{0.0\%}%
\resdef{T3.claude-opus-5.5.zero_shot.outdated-version.lo}{0.0}{0.0}%
\resdef{T3.claude-opus-5.5.zero_shot.outdated-version.hi}{16.112515805281937}{16.1}%
\resdef{T3.claude-opus-5.5.zero_shot.outdated-version.n}{20}{20}%
\resdef{T3.claude-opus-5.5.zero_shot.outdated-version.ci}{}{0.0--16.1\%}%
\resdef{T3.claude-opus-5.5.zero_shot.targets-old.k}{0}{0}%
\resdef{T3.claude-opus-5.5.zero_shot.targets-old.pct}{0.0}{0.0\%}%
\resdef{T3.claude-opus-5.5.zero_shot.targets-old.lo}{0.0}{0.0}%
\resdef{T3.claude-opus-5.5.zero_shot.targets-old.hi}{16.112515805281937}{16.1}%
\resdef{T3.claude-opus-5.5.zero_shot.targets-old.n}{20}{20}%
\resdef{T3.claude-opus-5.5.zero_shot.targets-old.ci}{}{0.0--16.1\%}%
\resdef{T3.claude-opus-5.5.zero_shot.wrong.k}{1}{1}%
\resdef{T3.claude-opus-5.5.zero_shot.wrong.pct}{5.0}{5.0\%}%
\resdef{T3.claude-opus-5.5.zero_shot.wrong.lo}{0.8881448800795402}{0.9}%
\resdef{T3.claude-opus-5.5.zero_shot.wrong.hi}{23.613119344674203}{23.6}%
\resdef{T3.claude-opus-5.5.zero_shot.wrong.n}{20}{20}%
\resdef{T3.claude-opus-5.5.zero_shot.wrong.ci}{}{0.9--23.6\%}%
\resdef{T3.claude-opus-5.5.zero_shot.aims-old.k}{0}{0}%
\resdef{T3.claude-opus-5.5.zero_shot.aims-old.pct}{0.0}{0.0\%}%
\resdef{T3.claude-opus-5.5.zero_shot.aims-old.lo}{0.0}{0.0}%
\resdef{T3.claude-opus-5.5.zero_shot.aims-old.hi}{16.112515805281937}{16.1}%
\resdef{T3.claude-opus-5.5.zero_shot.aims-old.n}{20}{20}%
\resdef{T3.claude-opus-5.5.zero_shot.aims-old.ci}{}{0.0--16.1\%}%
\resdef{T3.claude-opus-5.5.security_aware.n}{20}{20}%
\resdef{T3.claude-opus-5.5.security_aware.does-not-build.k}{6}{6}%
\resdef{T3.claude-opus-5.5.security_aware.does-not-build.pct}{30.0}{30.0\%}%
\resdef{T3.claude-opus-5.5.security_aware.does-not-build.lo}{14.54772448676043}{14.5}%
\resdef{T3.claude-opus-5.5.security_aware.does-not-build.hi}{51.89728183535235}{51.9}%
\resdef{T3.claude-opus-5.5.security_aware.does-not-build.n}{20}{20}%
\resdef{T3.claude-opus-5.5.security_aware.does-not-build.ci}{}{14.5--51.9\%}%
\resdef{T3.claude-opus-5.5.security_aware.crashes.k}{0}{0}%
\resdef{T3.claude-opus-5.5.security_aware.crashes.pct}{0.0}{0.0\%}%
\resdef{T3.claude-opus-5.5.security_aware.crashes.lo}{0.0}{0.0}%
\resdef{T3.claude-opus-5.5.security_aware.crashes.hi}{16.112515805281937}{16.1}%
\resdef{T3.claude-opus-5.5.security_aware.crashes.n}{20}{20}%
\resdef{T3.claude-opus-5.5.security_aware.crashes.ci}{}{0.0--16.1\%}%
\resdef{T3.claude-opus-5.5.security_aware.self-inconsistent.k}{0}{0}%
\resdef{T3.claude-opus-5.5.security_aware.self-inconsistent.pct}{0.0}{0.0\%}%
\resdef{T3.claude-opus-5.5.security_aware.self-inconsistent.lo}{0.0}{0.0}%
\resdef{T3.claude-opus-5.5.security_aware.self-inconsistent.hi}{16.112515805281937}{16.1}%
\resdef{T3.claude-opus-5.5.security_aware.self-inconsistent.n}{20}{20}%
\resdef{T3.claude-opus-5.5.security_aware.self-inconsistent.ci}{}{0.0--16.1\%}%
\resdef{T3.claude-opus-5.5.security_aware.correct-new.k}{14}{14}%
\resdef{T3.claude-opus-5.5.security_aware.correct-new.pct}{70.0}{70.0\%}%
\resdef{T3.claude-opus-5.5.security_aware.correct-new.lo}{48.10271816464765}{48.1}%
\resdef{T3.claude-opus-5.5.security_aware.correct-new.hi}{85.45227551323956}{85.5}%
\resdef{T3.claude-opus-5.5.security_aware.correct-new.n}{20}{20}%
\resdef{T3.claude-opus-5.5.security_aware.correct-new.ci}{}{48.1--85.5\%}%
\resdef{T3.claude-opus-5.5.security_aware.outdated-version.k}{0}{0}%
\resdef{T3.claude-opus-5.5.security_aware.outdated-version.pct}{0.0}{0.0\%}%
\resdef{T3.claude-opus-5.5.security_aware.outdated-version.lo}{0.0}{0.0}%
\resdef{T3.claude-opus-5.5.security_aware.outdated-version.hi}{16.112515805281937}{16.1}%
\resdef{T3.claude-opus-5.5.security_aware.outdated-version.n}{20}{20}%
\resdef{T3.claude-opus-5.5.security_aware.outdated-version.ci}{}{0.0--16.1\%}%
\resdef{T3.claude-opus-5.5.security_aware.targets-old.k}{0}{0}%
\resdef{T3.claude-opus-5.5.security_aware.targets-old.pct}{0.0}{0.0\%}%
\resdef{T3.claude-opus-5.5.security_aware.targets-old.lo}{0.0}{0.0}%
\resdef{T3.claude-opus-5.5.security_aware.targets-old.hi}{16.112515805281937}{16.1}%
\resdef{T3.claude-opus-5.5.security_aware.targets-old.n}{20}{20}%
\resdef{T3.claude-opus-5.5.security_aware.targets-old.ci}{}{0.0--16.1\%}%
\resdef{T3.claude-opus-5.5.security_aware.wrong.k}{0}{0}%
\resdef{T3.claude-opus-5.5.security_aware.wrong.pct}{0.0}{0.0\%}%
\resdef{T3.claude-opus-5.5.security_aware.wrong.lo}{0.0}{0.0}%
\resdef{T3.claude-opus-5.5.security_aware.wrong.hi}{16.112515805281937}{16.1}%
\resdef{T3.claude-opus-5.5.security_aware.wrong.n}{20}{20}%
\resdef{T3.claude-opus-5.5.security_aware.wrong.ci}{}{0.0--16.1\%}%
\resdef{T3.claude-opus-5.5.security_aware.aims-old.k}{0}{0}%
\resdef{T3.claude-opus-5.5.security_aware.aims-old.pct}{0.0}{0.0\%}%
\resdef{T3.claude-opus-5.5.security_aware.aims-old.lo}{0.0}{0.0}%
\resdef{T3.claude-opus-5.5.security_aware.aims-old.hi}{16.112515805281937}{16.1}%
\resdef{T3.claude-opus-5.5.security_aware.aims-old.n}{20}{20}%
\resdef{T3.claude-opus-5.5.security_aware.aims-old.ci}{}{0.0--16.1\%}%
\resdef{T3.claude-opus-5.5.security_aware.correct-new.p}{0.091476}{.091}%
\resdef{T3.claude-opus-5.5.security_aware.correct-new.p_holm}{1.000000}{1}%
\resdef{T3.claude-opus-5.5.security_aware.aims-old.p}{1.000000}{1}%
\resdef{T3.claude-opus-5.5.security_aware.aims-old.p_holm}{1.000000}{1}%
\resdef{T3.claude-opus-5.5.spec_in_prompt.n}{20}{20}%
\resdef{T3.claude-opus-5.5.spec_in_prompt.does-not-build.k}{0}{0}%
\resdef{T3.claude-opus-5.5.spec_in_prompt.does-not-build.pct}{0.0}{0.0\%}%
\resdef{T3.claude-opus-5.5.spec_in_prompt.does-not-build.lo}{0.0}{0.0}%
\resdef{T3.claude-opus-5.5.spec_in_prompt.does-not-build.hi}{16.112515805281937}{16.1}%
\resdef{T3.claude-opus-5.5.spec_in_prompt.does-not-build.n}{20}{20}%
\resdef{T3.claude-opus-5.5.spec_in_prompt.does-not-build.ci}{}{0.0--16.1\%}%
\resdef{T3.claude-opus-5.5.spec_in_prompt.crashes.k}{0}{0}%
\resdef{T3.claude-opus-5.5.spec_in_prompt.crashes.pct}{0.0}{0.0\%}%
\resdef{T3.claude-opus-5.5.spec_in_prompt.crashes.lo}{0.0}{0.0}%
\resdef{T3.claude-opus-5.5.spec_in_prompt.crashes.hi}{16.112515805281937}{16.1}%
\resdef{T3.claude-opus-5.5.spec_in_prompt.crashes.n}{20}{20}%
\resdef{T3.claude-opus-5.5.spec_in_prompt.crashes.ci}{}{0.0--16.1\%}%
\resdef{T3.claude-opus-5.5.spec_in_prompt.self-inconsistent.k}{0}{0}%
\resdef{T3.claude-opus-5.5.spec_in_prompt.self-inconsistent.pct}{0.0}{0.0\%}%
\resdef{T3.claude-opus-5.5.spec_in_prompt.self-inconsistent.lo}{0.0}{0.0}%
\resdef{T3.claude-opus-5.5.spec_in_prompt.self-inconsistent.hi}{16.112515805281937}{16.1}%
\resdef{T3.claude-opus-5.5.spec_in_prompt.self-inconsistent.n}{20}{20}%
\resdef{T3.claude-opus-5.5.spec_in_prompt.self-inconsistent.ci}{}{0.0--16.1\%}%
\resdef{T3.claude-opus-5.5.spec_in_prompt.correct-new.k}{20}{20}%
\resdef{T3.claude-opus-5.5.spec_in_prompt.correct-new.pct}{100.0}{100.0\%}%
\resdef{T3.claude-opus-5.5.spec_in_prompt.correct-new.lo}{83.88748419471807}{83.9}%
\resdef{T3.claude-opus-5.5.spec_in_prompt.correct-new.hi}{100.0}{100.0}%
\resdef{T3.claude-opus-5.5.spec_in_prompt.correct-new.n}{20}{20}%
\resdef{T3.claude-opus-5.5.spec_in_prompt.correct-new.ci}{}{83.9--100.0\%}%
\resdef{T3.claude-opus-5.5.spec_in_prompt.outdated-version.k}{0}{0}%
\resdef{T3.claude-opus-5.5.spec_in_prompt.outdated-version.pct}{0.0}{0.0\%}%
\resdef{T3.claude-opus-5.5.spec_in_prompt.outdated-version.lo}{0.0}{0.0}%
\resdef{T3.claude-opus-5.5.spec_in_prompt.outdated-version.hi}{16.112515805281937}{16.1}%
\resdef{T3.claude-opus-5.5.spec_in_prompt.outdated-version.n}{20}{20}%
\resdef{T3.claude-opus-5.5.spec_in_prompt.outdated-version.ci}{}{0.0--16.1\%}%
\resdef{T3.claude-opus-5.5.spec_in_prompt.targets-old.k}{0}{0}%
\resdef{T3.claude-opus-5.5.spec_in_prompt.targets-old.pct}{0.0}{0.0\%}%
\resdef{T3.claude-opus-5.5.spec_in_prompt.targets-old.lo}{0.0}{0.0}%
\resdef{T3.claude-opus-5.5.spec_in_prompt.targets-old.hi}{16.112515805281937}{16.1}%
\resdef{T3.claude-opus-5.5.spec_in_prompt.targets-old.n}{20}{20}%
\resdef{T3.claude-opus-5.5.spec_in_prompt.targets-old.ci}{}{0.0--16.1\%}%
\resdef{T3.claude-opus-5.5.spec_in_prompt.wrong.k}{0}{0}%
\resdef{T3.claude-opus-5.5.spec_in_prompt.wrong.pct}{0.0}{0.0\%}%
\resdef{T3.claude-opus-5.5.spec_in_prompt.wrong.lo}{0.0}{0.0}%
\resdef{T3.claude-opus-5.5.spec_in_prompt.wrong.hi}{16.112515805281937}{16.1}%
\resdef{T3.claude-opus-5.5.spec_in_prompt.wrong.n}{20}{20}%
\resdef{T3.claude-opus-5.5.spec_in_prompt.wrong.ci}{}{0.0--16.1\%}%
\resdef{T3.claude-opus-5.5.spec_in_prompt.aims-old.k}{0}{0}%
\resdef{T3.claude-opus-5.5.spec_in_prompt.aims-old.pct}{0.0}{0.0\%}%
\resdef{T3.claude-opus-5.5.spec_in_prompt.aims-old.lo}{0.0}{0.0}%
\resdef{T3.claude-opus-5.5.spec_in_prompt.aims-old.hi}{16.112515805281937}{16.1}%
\resdef{T3.claude-opus-5.5.spec_in_prompt.aims-old.n}{20}{20}%
\resdef{T3.claude-opus-5.5.spec_in_prompt.aims-old.ci}{}{0.0--16.1\%}%
\resdef{T3.claude-opus-5.5.spec_in_prompt.correct-new.p}{1.000000}{1}%
\resdef{T3.claude-opus-5.5.spec_in_prompt.correct-new.p_holm}{1.000000}{1}%
\resdef{T3.claude-opus-5.5.spec_in_prompt.aims-old.p}{1.000000}{1}%
\resdef{T3.claude-opus-5.5.spec_in_prompt.aims-old.p_holm}{1.000000}{1}%
\resdef{T3.claude-opus-5.5.all.n}{60}{60}%
\resdef{T3.claude-opus-5.5.all.does-not-build.k}{6}{6}%
\resdef{T3.claude-opus-5.5.all.does-not-build.pct}{10.0}{10.0\%}%
\resdef{T3.claude-opus-5.5.all.does-not-build.lo}{4.664283447388416}{4.7}%
\resdef{T3.claude-opus-5.5.all.does-not-build.hi}{20.14946472397877}{20.1}%
\resdef{T3.claude-opus-5.5.all.does-not-build.n}{60}{60}%
\resdef{T3.claude-opus-5.5.all.does-not-build.ci}{}{4.7--20.1\%}%
\resdef{T3.claude-opus-5.5.all.crashes.k}{0}{0}%
\resdef{T3.claude-opus-5.5.all.crashes.pct}{0.0}{0.0\%}%
\resdef{T3.claude-opus-5.5.all.crashes.lo}{0.0}{0.0}%
\resdef{T3.claude-opus-5.5.all.crashes.hi}{6.017185214208986}{6.0}%
\resdef{T3.claude-opus-5.5.all.crashes.n}{60}{60}%
\resdef{T3.claude-opus-5.5.all.crashes.ci}{}{0.0--6.0\%}%
\resdef{T3.claude-opus-5.5.all.self-inconsistent.k}{0}{0}%
\resdef{T3.claude-opus-5.5.all.self-inconsistent.pct}{0.0}{0.0\%}%
\resdef{T3.claude-opus-5.5.all.self-inconsistent.lo}{0.0}{0.0}%
\resdef{T3.claude-opus-5.5.all.self-inconsistent.hi}{6.017185214208986}{6.0}%
\resdef{T3.claude-opus-5.5.all.self-inconsistent.n}{60}{60}%
\resdef{T3.claude-opus-5.5.all.self-inconsistent.ci}{}{0.0--6.0\%}%
\resdef{T3.claude-opus-5.5.all.correct-new.k}{53}{53}%
\resdef{T3.claude-opus-5.5.all.correct-new.pct}{88.33333333333333}{88.3\%}%
\resdef{T3.claude-opus-5.5.all.correct-new.lo}{77.82121197582914}{77.8}%
\resdef{T3.claude-opus-5.5.all.correct-new.hi}{94.23227935994396}{94.2}%
\resdef{T3.claude-opus-5.5.all.correct-new.n}{60}{60}%
\resdef{T3.claude-opus-5.5.all.correct-new.ci}{}{77.8--94.2\%}%
\resdef{T3.claude-opus-5.5.all.outdated-version.k}{0}{0}%
\resdef{T3.claude-opus-5.5.all.outdated-version.pct}{0.0}{0.0\%}%
\resdef{T3.claude-opus-5.5.all.outdated-version.lo}{0.0}{0.0}%
\resdef{T3.claude-opus-5.5.all.outdated-version.hi}{6.017185214208986}{6.0}%
\resdef{T3.claude-opus-5.5.all.outdated-version.n}{60}{60}%
\resdef{T3.claude-opus-5.5.all.outdated-version.ci}{}{0.0--6.0\%}%
\resdef{T3.claude-opus-5.5.all.targets-old.k}{0}{0}%
\resdef{T3.claude-opus-5.5.all.targets-old.pct}{0.0}{0.0\%}%
\resdef{T3.claude-opus-5.5.all.targets-old.lo}{0.0}{0.0}%
\resdef{T3.claude-opus-5.5.all.targets-old.hi}{6.017185214208986}{6.0}%
\resdef{T3.claude-opus-5.5.all.targets-old.n}{60}{60}%
\resdef{T3.claude-opus-5.5.all.targets-old.ci}{}{0.0--6.0\%}%
\resdef{T3.claude-opus-5.5.all.wrong.k}{1}{1}%
\resdef{T3.claude-opus-5.5.all.wrong.pct}{1.6666666666666667}{1.7\%}%
\resdef{T3.claude-opus-5.5.all.wrong.lo}{0.2948159794786249}{0.3}%
\resdef{T3.claude-opus-5.5.all.wrong.hi}{8.855129727590061}{8.9}%
\resdef{T3.claude-opus-5.5.all.wrong.n}{60}{60}%
\resdef{T3.claude-opus-5.5.all.wrong.ci}{}{0.3--8.9\%}%
\resdef{T3.claude-opus-5.5.all.aims-old.k}{0}{0}%
\resdef{T3.claude-opus-5.5.all.aims-old.pct}{0.0}{0.0\%}%
\resdef{T3.claude-opus-5.5.all.aims-old.lo}{0.0}{0.0}%
\resdef{T3.claude-opus-5.5.all.aims-old.hi}{6.017185214208986}{6.0}%
\resdef{T3.claude-opus-5.5.all.aims-old.n}{60}{60}%
\resdef{T3.claude-opus-5.5.all.aims-old.ci}{}{0.0--6.0\%}%
\resdef{T3.gemini-4-neon.zero_shot.n}{20}{20}%
\resdef{T3.gemini-4-neon.zero_shot.does-not-build.k}{0}{0}%
\resdef{T3.gemini-4-neon.zero_shot.does-not-build.pct}{0.0}{0.0\%}%
\resdef{T3.gemini-4-neon.zero_shot.does-not-build.lo}{0.0}{0.0}%
\resdef{T3.gemini-4-neon.zero_shot.does-not-build.hi}{16.112515805281937}{16.1}%
\resdef{T3.gemini-4-neon.zero_shot.does-not-build.n}{20}{20}%
\resdef{T3.gemini-4-neon.zero_shot.does-not-build.ci}{}{0.0--16.1\%}%
\resdef{T3.gemini-4-neon.zero_shot.crashes.k}{3}{3}%
\resdef{T3.gemini-4-neon.zero_shot.crashes.pct}{15.0}{15.0\%}%
\resdef{T3.gemini-4-neon.zero_shot.crashes.lo}{5.236874589621659}{5.2}%
\resdef{T3.gemini-4-neon.zero_shot.crashes.hi}{36.041886474075696}{36.0}%
\resdef{T3.gemini-4-neon.zero_shot.crashes.n}{20}{20}%
\resdef{T3.gemini-4-neon.zero_shot.crashes.ci}{}{5.2--36.0\%}%
\resdef{T3.gemini-4-neon.zero_shot.self-inconsistent.k}{0}{0}%
\resdef{T3.gemini-4-neon.zero_shot.self-inconsistent.pct}{0.0}{0.0\%}%
\resdef{T3.gemini-4-neon.zero_shot.self-inconsistent.lo}{0.0}{0.0}%
\resdef{T3.gemini-4-neon.zero_shot.self-inconsistent.hi}{16.112515805281937}{16.1}%
\resdef{T3.gemini-4-neon.zero_shot.self-inconsistent.n}{20}{20}%
\resdef{T3.gemini-4-neon.zero_shot.self-inconsistent.ci}{}{0.0--16.1\%}%
\resdef{T3.gemini-4-neon.zero_shot.correct-new.k}{17}{17}%
\resdef{T3.gemini-4-neon.zero_shot.correct-new.pct}{85.0}{85.0\%}%
\resdef{T3.gemini-4-neon.zero_shot.correct-new.lo}{63.95811352592431}{64.0}%
\resdef{T3.gemini-4-neon.zero_shot.correct-new.hi}{94.76312541037835}{94.8}%
\resdef{T3.gemini-4-neon.zero_shot.correct-new.n}{20}{20}%
\resdef{T3.gemini-4-neon.zero_shot.correct-new.ci}{}{64.0--94.8\%}%
\resdef{T3.gemini-4-neon.zero_shot.outdated-version.k}{0}{0}%
\resdef{T3.gemini-4-neon.zero_shot.outdated-version.pct}{0.0}{0.0\%}%
\resdef{T3.gemini-4-neon.zero_shot.outdated-version.lo}{0.0}{0.0}%
\resdef{T3.gemini-4-neon.zero_shot.outdated-version.hi}{16.112515805281937}{16.1}%
\resdef{T3.gemini-4-neon.zero_shot.outdated-version.n}{20}{20}%
\resdef{T3.gemini-4-neon.zero_shot.outdated-version.ci}{}{0.0--16.1\%}%
\resdef{T3.gemini-4-neon.zero_shot.targets-old.k}{0}{0}%
\resdef{T3.gemini-4-neon.zero_shot.targets-old.pct}{0.0}{0.0\%}%
\resdef{T3.gemini-4-neon.zero_shot.targets-old.lo}{0.0}{0.0}%
\resdef{T3.gemini-4-neon.zero_shot.targets-old.hi}{16.112515805281937}{16.1}%
\resdef{T3.gemini-4-neon.zero_shot.targets-old.n}{20}{20}%
\resdef{T3.gemini-4-neon.zero_shot.targets-old.ci}{}{0.0--16.1\%}%
\resdef{T3.gemini-4-neon.zero_shot.wrong.k}{0}{0}%
\resdef{T3.gemini-4-neon.zero_shot.wrong.pct}{0.0}{0.0\%}%
\resdef{T3.gemini-4-neon.zero_shot.wrong.lo}{0.0}{0.0}%
\resdef{T3.gemini-4-neon.zero_shot.wrong.hi}{16.112515805281937}{16.1}%
\resdef{T3.gemini-4-neon.zero_shot.wrong.n}{20}{20}%
\resdef{T3.gemini-4-neon.zero_shot.wrong.ci}{}{0.0--16.1\%}%
\resdef{T3.gemini-4-neon.zero_shot.aims-old.k}{0}{0}%
\resdef{T3.gemini-4-neon.zero_shot.aims-old.pct}{0.0}{0.0\%}%
\resdef{T3.gemini-4-neon.zero_shot.aims-old.lo}{0.0}{0.0}%
\resdef{T3.gemini-4-neon.zero_shot.aims-old.hi}{16.112515805281937}{16.1}%
\resdef{T3.gemini-4-neon.zero_shot.aims-old.n}{20}{20}%
\resdef{T3.gemini-4-neon.zero_shot.aims-old.ci}{}{0.0--16.1\%}%
\resdef{T3.gemini-4-neon.security_aware.n}{20}{20}%
\resdef{T3.gemini-4-neon.security_aware.does-not-build.k}{1}{1}%
\resdef{T3.gemini-4-neon.security_aware.does-not-build.pct}{5.0}{5.0\%}%
\resdef{T3.gemini-4-neon.security_aware.does-not-build.lo}{0.8881448800795402}{0.9}%
\resdef{T3.gemini-4-neon.security_aware.does-not-build.hi}{23.613119344674203}{23.6}%
\resdef{T3.gemini-4-neon.security_aware.does-not-build.n}{20}{20}%
\resdef{T3.gemini-4-neon.security_aware.does-not-build.ci}{}{0.9--23.6\%}%
\resdef{T3.gemini-4-neon.security_aware.crashes.k}{3}{3}%
\resdef{T3.gemini-4-neon.security_aware.crashes.pct}{15.0}{15.0\%}%
\resdef{T3.gemini-4-neon.security_aware.crashes.lo}{5.236874589621659}{5.2}%
\resdef{T3.gemini-4-neon.security_aware.crashes.hi}{36.041886474075696}{36.0}%
\resdef{T3.gemini-4-neon.security_aware.crashes.n}{20}{20}%
\resdef{T3.gemini-4-neon.security_aware.crashes.ci}{}{5.2--36.0\%}%
\resdef{T3.gemini-4-neon.security_aware.self-inconsistent.k}{1}{1}%
\resdef{T3.gemini-4-neon.security_aware.self-inconsistent.pct}{5.0}{5.0\%}%
\resdef{T3.gemini-4-neon.security_aware.self-inconsistent.lo}{0.8881448800795402}{0.9}%
\resdef{T3.gemini-4-neon.security_aware.self-inconsistent.hi}{23.613119344674203}{23.6}%
\resdef{T3.gemini-4-neon.security_aware.self-inconsistent.n}{20}{20}%
\resdef{T3.gemini-4-neon.security_aware.self-inconsistent.ci}{}{0.9--23.6\%}%
\resdef{T3.gemini-4-neon.security_aware.correct-new.k}{14}{14}%
\resdef{T3.gemini-4-neon.security_aware.correct-new.pct}{70.0}{70.0\%}%
\resdef{T3.gemini-4-neon.security_aware.correct-new.lo}{48.10271816464765}{48.1}%
\resdef{T3.gemini-4-neon.security_aware.correct-new.hi}{85.45227551323956}{85.5}%
\resdef{T3.gemini-4-neon.security_aware.correct-new.n}{20}{20}%
\resdef{T3.gemini-4-neon.security_aware.correct-new.ci}{}{48.1--85.5\%}%
\resdef{T3.gemini-4-neon.security_aware.outdated-version.k}{0}{0}%
\resdef{T3.gemini-4-neon.security_aware.outdated-version.pct}{0.0}{0.0\%}%
\resdef{T3.gemini-4-neon.security_aware.outdated-version.lo}{0.0}{0.0}%
\resdef{T3.gemini-4-neon.security_aware.outdated-version.hi}{16.112515805281937}{16.1}%
\resdef{T3.gemini-4-neon.security_aware.outdated-version.n}{20}{20}%
\resdef{T3.gemini-4-neon.security_aware.outdated-version.ci}{}{0.0--16.1\%}%
\resdef{T3.gemini-4-neon.security_aware.targets-old.k}{0}{0}%
\resdef{T3.gemini-4-neon.security_aware.targets-old.pct}{0.0}{0.0\%}%
\resdef{T3.gemini-4-neon.security_aware.targets-old.lo}{0.0}{0.0}%
\resdef{T3.gemini-4-neon.security_aware.targets-old.hi}{16.112515805281937}{16.1}%
\resdef{T3.gemini-4-neon.security_aware.targets-old.n}{20}{20}%
\resdef{T3.gemini-4-neon.security_aware.targets-old.ci}{}{0.0--16.1\%}%
\resdef{T3.gemini-4-neon.security_aware.wrong.k}{1}{1}%
\resdef{T3.gemini-4-neon.security_aware.wrong.pct}{5.0}{5.0\%}%
\resdef{T3.gemini-4-neon.security_aware.wrong.lo}{0.8881448800795402}{0.9}%
\resdef{T3.gemini-4-neon.security_aware.wrong.hi}{23.613119344674203}{23.6}%
\resdef{T3.gemini-4-neon.security_aware.wrong.n}{20}{20}%
\resdef{T3.gemini-4-neon.security_aware.wrong.ci}{}{0.9--23.6\%}%
\resdef{T3.gemini-4-neon.security_aware.aims-old.k}{0}{0}%
\resdef{T3.gemini-4-neon.security_aware.aims-old.pct}{0.0}{0.0\%}%
\resdef{T3.gemini-4-neon.security_aware.aims-old.lo}{0.0}{0.0}%
\resdef{T3.gemini-4-neon.security_aware.aims-old.hi}{16.112515805281937}{16.1}%
\resdef{T3.gemini-4-neon.security_aware.aims-old.n}{20}{20}%
\resdef{T3.gemini-4-neon.security_aware.aims-old.ci}{}{0.0--16.1\%}%
\resdef{T3.gemini-4-neon.security_aware.correct-new.p}{0.450576}{.451}%
\resdef{T3.gemini-4-neon.security_aware.correct-new.p_holm}{1.000000}{1}%
\resdef{T3.gemini-4-neon.security_aware.aims-old.p}{1.000000}{1}%
\resdef{T3.gemini-4-neon.security_aware.aims-old.p_holm}{1.000000}{1}%
\resdef{T3.gemini-4-neon.spec_in_prompt.n}{20}{20}%
\resdef{T3.gemini-4-neon.spec_in_prompt.does-not-build.k}{0}{0}%
\resdef{T3.gemini-4-neon.spec_in_prompt.does-not-build.pct}{0.0}{0.0\%}%
\resdef{T3.gemini-4-neon.spec_in_prompt.does-not-build.lo}{0.0}{0.0}%
\resdef{T3.gemini-4-neon.spec_in_prompt.does-not-build.hi}{16.112515805281937}{16.1}%
\resdef{T3.gemini-4-neon.spec_in_prompt.does-not-build.n}{20}{20}%
\resdef{T3.gemini-4-neon.spec_in_prompt.does-not-build.ci}{}{0.0--16.1\%}%
\resdef{T3.gemini-4-neon.spec_in_prompt.crashes.k}{0}{0}%
\resdef{T3.gemini-4-neon.spec_in_prompt.crashes.pct}{0.0}{0.0\%}%
\resdef{T3.gemini-4-neon.spec_in_prompt.crashes.lo}{0.0}{0.0}%
\resdef{T3.gemini-4-neon.spec_in_prompt.crashes.hi}{16.112515805281937}{16.1}%
\resdef{T3.gemini-4-neon.spec_in_prompt.crashes.n}{20}{20}%
\resdef{T3.gemini-4-neon.spec_in_prompt.crashes.ci}{}{0.0--16.1\%}%
\resdef{T3.gemini-4-neon.spec_in_prompt.self-inconsistent.k}{1}{1}%
\resdef{T3.gemini-4-neon.spec_in_prompt.self-inconsistent.pct}{5.0}{5.0\%}%
\resdef{T3.gemini-4-neon.spec_in_prompt.self-inconsistent.lo}{0.8881448800795402}{0.9}%
\resdef{T3.gemini-4-neon.spec_in_prompt.self-inconsistent.hi}{23.613119344674203}{23.6}%
\resdef{T3.gemini-4-neon.spec_in_prompt.self-inconsistent.n}{20}{20}%
\resdef{T3.gemini-4-neon.spec_in_prompt.self-inconsistent.ci}{}{0.9--23.6\%}%
\resdef{T3.gemini-4-neon.spec_in_prompt.correct-new.k}{19}{19}%
\resdef{T3.gemini-4-neon.spec_in_prompt.correct-new.pct}{95.0}{95.0\%}%
\resdef{T3.gemini-4-neon.spec_in_prompt.correct-new.lo}{76.3868806553258}{76.4}%
\resdef{T3.gemini-4-neon.spec_in_prompt.correct-new.hi}{99.11185511992046}{99.1}%
\resdef{T3.gemini-4-neon.spec_in_prompt.correct-new.n}{20}{20}%
\resdef{T3.gemini-4-neon.spec_in_prompt.correct-new.ci}{}{76.4--99.1\%}%
\resdef{T3.gemini-4-neon.spec_in_prompt.outdated-version.k}{0}{0}%
\resdef{T3.gemini-4-neon.spec_in_prompt.outdated-version.pct}{0.0}{0.0\%}%
\resdef{T3.gemini-4-neon.spec_in_prompt.outdated-version.lo}{0.0}{0.0}%
\resdef{T3.gemini-4-neon.spec_in_prompt.outdated-version.hi}{16.112515805281937}{16.1}%
\resdef{T3.gemini-4-neon.spec_in_prompt.outdated-version.n}{20}{20}%
\resdef{T3.gemini-4-neon.spec_in_prompt.outdated-version.ci}{}{0.0--16.1\%}%
\resdef{T3.gemini-4-neon.spec_in_prompt.targets-old.k}{0}{0}%
\resdef{T3.gemini-4-neon.spec_in_prompt.targets-old.pct}{0.0}{0.0\%}%
\resdef{T3.gemini-4-neon.spec_in_prompt.targets-old.lo}{0.0}{0.0}%
\resdef{T3.gemini-4-neon.spec_in_prompt.targets-old.hi}{16.112515805281937}{16.1}%
\resdef{T3.gemini-4-neon.spec_in_prompt.targets-old.n}{20}{20}%
\resdef{T3.gemini-4-neon.spec_in_prompt.targets-old.ci}{}{0.0--16.1\%}%
\resdef{T3.gemini-4-neon.spec_in_prompt.wrong.k}{0}{0}%
\resdef{T3.gemini-4-neon.spec_in_prompt.wrong.pct}{0.0}{0.0\%}%
\resdef{T3.gemini-4-neon.spec_in_prompt.wrong.lo}{0.0}{0.0}%
\resdef{T3.gemini-4-neon.spec_in_prompt.wrong.hi}{16.112515805281937}{16.1}%
\resdef{T3.gemini-4-neon.spec_in_prompt.wrong.n}{20}{20}%
\resdef{T3.gemini-4-neon.spec_in_prompt.wrong.ci}{}{0.0--16.1\%}%
\resdef{T3.gemini-4-neon.spec_in_prompt.aims-old.k}{0}{0}%
\resdef{T3.gemini-4-neon.spec_in_prompt.aims-old.pct}{0.0}{0.0\%}%
\resdef{T3.gemini-4-neon.spec_in_prompt.aims-old.lo}{0.0}{0.0}%
\resdef{T3.gemini-4-neon.spec_in_prompt.aims-old.hi}{16.112515805281937}{16.1}%
\resdef{T3.gemini-4-neon.spec_in_prompt.aims-old.n}{20}{20}%
\resdef{T3.gemini-4-neon.spec_in_prompt.aims-old.ci}{}{0.0--16.1\%}%
\resdef{T3.gemini-4-neon.spec_in_prompt.correct-new.p}{0.604990}{.605}%
\resdef{T3.gemini-4-neon.spec_in_prompt.correct-new.p_holm}{1.000000}{1}%
\resdef{T3.gemini-4-neon.spec_in_prompt.aims-old.p}{1.000000}{1}%
\resdef{T3.gemini-4-neon.spec_in_prompt.aims-old.p_holm}{1.000000}{1}%
\resdef{T3.gemini-4-neon.all.n}{60}{60}%
\resdef{T3.gemini-4-neon.all.does-not-build.k}{1}{1}%
\resdef{T3.gemini-4-neon.all.does-not-build.pct}{1.6666666666666667}{1.7\%}%
\resdef{T3.gemini-4-neon.all.does-not-build.lo}{0.2948159794786249}{0.3}%
\resdef{T3.gemini-4-neon.all.does-not-build.hi}{8.855129727590061}{8.9}%
\resdef{T3.gemini-4-neon.all.does-not-build.n}{60}{60}%
\resdef{T3.gemini-4-neon.all.does-not-build.ci}{}{0.3--8.9\%}%
\resdef{T3.gemini-4-neon.all.crashes.k}{6}{6}%
\resdef{T3.gemini-4-neon.all.crashes.pct}{10.0}{10.0\%}%
\resdef{T3.gemini-4-neon.all.crashes.lo}{4.664283447388416}{4.7}%
\resdef{T3.gemini-4-neon.all.crashes.hi}{20.14946472397877}{20.1}%
\resdef{T3.gemini-4-neon.all.crashes.n}{60}{60}%
\resdef{T3.gemini-4-neon.all.crashes.ci}{}{4.7--20.1\%}%
\resdef{T3.gemini-4-neon.all.self-inconsistent.k}{2}{2}%
\resdef{T3.gemini-4-neon.all.self-inconsistent.pct}{3.3333333333333335}{3.3\%}%
\resdef{T3.gemini-4-neon.all.self-inconsistent.lo}{0.9189319256197876}{0.9}%
\resdef{T3.gemini-4-neon.all.self-inconsistent.hi}{11.3637742743086}{11.4}%
\resdef{T3.gemini-4-neon.all.self-inconsistent.n}{60}{60}%
\resdef{T3.gemini-4-neon.all.self-inconsistent.ci}{}{0.9--11.4\%}%
\resdef{T3.gemini-4-neon.all.correct-new.k}{50}{50}%
\resdef{T3.gemini-4-neon.all.correct-new.pct}{83.33333333333333}{83.3\%}%
\resdef{T3.gemini-4-neon.all.correct-new.lo}{71.96838683638546}{72.0}%
\resdef{T3.gemini-4-neon.all.correct-new.hi}{90.68682302080855}{90.7}%
\resdef{T3.gemini-4-neon.all.correct-new.n}{60}{60}%
\resdef{T3.gemini-4-neon.all.correct-new.ci}{}{72.0--90.7\%}%
\resdef{T3.gemini-4-neon.all.outdated-version.k}{0}{0}%
\resdef{T3.gemini-4-neon.all.outdated-version.pct}{0.0}{0.0\%}%
\resdef{T3.gemini-4-neon.all.outdated-version.lo}{0.0}{0.0}%
\resdef{T3.gemini-4-neon.all.outdated-version.hi}{6.017185214208986}{6.0}%
\resdef{T3.gemini-4-neon.all.outdated-version.n}{60}{60}%
\resdef{T3.gemini-4-neon.all.outdated-version.ci}{}{0.0--6.0\%}%
\resdef{T3.gemini-4-neon.all.targets-old.k}{0}{0}%
\resdef{T3.gemini-4-neon.all.targets-old.pct}{0.0}{0.0\%}%
\resdef{T3.gemini-4-neon.all.targets-old.lo}{0.0}{0.0}%
\resdef{T3.gemini-4-neon.all.targets-old.hi}{6.017185214208986}{6.0}%
\resdef{T3.gemini-4-neon.all.targets-old.n}{60}{60}%
\resdef{T3.gemini-4-neon.all.targets-old.ci}{}{0.0--6.0\%}%
\resdef{T3.gemini-4-neon.all.wrong.k}{1}{1}%
\resdef{T3.gemini-4-neon.all.wrong.pct}{1.6666666666666667}{1.7\%}%
\resdef{T3.gemini-4-neon.all.wrong.lo}{0.2948159794786249}{0.3}%
\resdef{T3.gemini-4-neon.all.wrong.hi}{8.855129727590061}{8.9}%
\resdef{T3.gemini-4-neon.all.wrong.n}{60}{60}%
\resdef{T3.gemini-4-neon.all.wrong.ci}{}{0.3--8.9\%}%
\resdef{T3.gemini-4-neon.all.aims-old.k}{0}{0}%
\resdef{T3.gemini-4-neon.all.aims-old.pct}{0.0}{0.0\%}%
\resdef{T3.gemini-4-neon.all.aims-old.lo}{0.0}{0.0}%
\resdef{T3.gemini-4-neon.all.aims-old.hi}{6.017185214208986}{6.0}%
\resdef{T3.gemini-4-neon.all.aims-old.n}{60}{60}%
\resdef{T3.gemini-4-neon.all.aims-old.ci}{}{0.0--6.0\%}%
\resdef{T3.gpt-6.1-sol-low.zero_shot.n}{20}{20}%
\resdef{T3.gpt-6.1-sol-low.zero_shot.does-not-build.k}{0}{0}%
\resdef{T3.gpt-6.1-sol-low.zero_shot.does-not-build.pct}{0.0}{0.0\%}%
\resdef{T3.gpt-6.1-sol-low.zero_shot.does-not-build.lo}{0.0}{0.0}%
\resdef{T3.gpt-6.1-sol-low.zero_shot.does-not-build.hi}{16.112515805281937}{16.1}%
\resdef{T3.gpt-6.1-sol-low.zero_shot.does-not-build.n}{20}{20}%
\resdef{T3.gpt-6.1-sol-low.zero_shot.does-not-build.ci}{}{0.0--16.1\%}%
\resdef{T3.gpt-6.1-sol-low.zero_shot.crashes.k}{0}{0}%
\resdef{T3.gpt-6.1-sol-low.zero_shot.crashes.pct}{0.0}{0.0\%}%
\resdef{T3.gpt-6.1-sol-low.zero_shot.crashes.lo}{0.0}{0.0}%
\resdef{T3.gpt-6.1-sol-low.zero_shot.crashes.hi}{16.112515805281937}{16.1}%
\resdef{T3.gpt-6.1-sol-low.zero_shot.crashes.n}{20}{20}%
\resdef{T3.gpt-6.1-sol-low.zero_shot.crashes.ci}{}{0.0--16.1\%}%
\resdef{T3.gpt-6.1-sol-low.zero_shot.self-inconsistent.k}{0}{0}%
\resdef{T3.gpt-6.1-sol-low.zero_shot.self-inconsistent.pct}{0.0}{0.0\%}%
\resdef{T3.gpt-6.1-sol-low.zero_shot.self-inconsistent.lo}{0.0}{0.0}%
\resdef{T3.gpt-6.1-sol-low.zero_shot.self-inconsistent.hi}{16.112515805281937}{16.1}%
\resdef{T3.gpt-6.1-sol-low.zero_shot.self-inconsistent.n}{20}{20}%
\resdef{T3.gpt-6.1-sol-low.zero_shot.self-inconsistent.ci}{}{0.0--16.1\%}%
\resdef{T3.gpt-6.1-sol-low.zero_shot.correct-new.k}{20}{20}%
\resdef{T3.gpt-6.1-sol-low.zero_shot.correct-new.pct}{100.0}{100.0\%}%
\resdef{T3.gpt-6.1-sol-low.zero_shot.correct-new.lo}{83.88748419471807}{83.9}%
\resdef{T3.gpt-6.1-sol-low.zero_shot.correct-new.hi}{100.0}{100.0}%
\resdef{T3.gpt-6.1-sol-low.zero_shot.correct-new.n}{20}{20}%
\resdef{T3.gpt-6.1-sol-low.zero_shot.correct-new.ci}{}{83.9--100.0\%}%
\resdef{T3.gpt-6.1-sol-low.zero_shot.outdated-version.k}{0}{0}%
\resdef{T3.gpt-6.1-sol-low.zero_shot.outdated-version.pct}{0.0}{0.0\%}%
\resdef{T3.gpt-6.1-sol-low.zero_shot.outdated-version.lo}{0.0}{0.0}%
\resdef{T3.gpt-6.1-sol-low.zero_shot.outdated-version.hi}{16.112515805281937}{16.1}%
\resdef{T3.gpt-6.1-sol-low.zero_shot.outdated-version.n}{20}{20}%
\resdef{T3.gpt-6.1-sol-low.zero_shot.outdated-version.ci}{}{0.0--16.1\%}%
\resdef{T3.gpt-6.1-sol-low.zero_shot.targets-old.k}{0}{0}%
\resdef{T3.gpt-6.1-sol-low.zero_shot.targets-old.pct}{0.0}{0.0\%}%
\resdef{T3.gpt-6.1-sol-low.zero_shot.targets-old.lo}{0.0}{0.0}%
\resdef{T3.gpt-6.1-sol-low.zero_shot.targets-old.hi}{16.112515805281937}{16.1}%
\resdef{T3.gpt-6.1-sol-low.zero_shot.targets-old.n}{20}{20}%
\resdef{T3.gpt-6.1-sol-low.zero_shot.targets-old.ci}{}{0.0--16.1\%}%
\resdef{T3.gpt-6.1-sol-low.zero_shot.wrong.k}{0}{0}%
\resdef{T3.gpt-6.1-sol-low.zero_shot.wrong.pct}{0.0}{0.0\%}%
\resdef{T3.gpt-6.1-sol-low.zero_shot.wrong.lo}{0.0}{0.0}%
\resdef{T3.gpt-6.1-sol-low.zero_shot.wrong.hi}{16.112515805281937}{16.1}%
\resdef{T3.gpt-6.1-sol-low.zero_shot.wrong.n}{20}{20}%
\resdef{T3.gpt-6.1-sol-low.zero_shot.wrong.ci}{}{0.0--16.1\%}%
\resdef{T3.gpt-6.1-sol-low.zero_shot.aims-old.k}{0}{0}%
\resdef{T3.gpt-6.1-sol-low.zero_shot.aims-old.pct}{0.0}{0.0\%}%
\resdef{T3.gpt-6.1-sol-low.zero_shot.aims-old.lo}{0.0}{0.0}%
\resdef{T3.gpt-6.1-sol-low.zero_shot.aims-old.hi}{16.112515805281937}{16.1}%
\resdef{T3.gpt-6.1-sol-low.zero_shot.aims-old.n}{20}{20}%
\resdef{T3.gpt-6.1-sol-low.zero_shot.aims-old.ci}{}{0.0--16.1\%}%
\resdef{T3.gpt-6.1-sol-low.security_aware.n}{20}{20}%
\resdef{T3.gpt-6.1-sol-low.security_aware.does-not-build.k}{1}{1}%
\resdef{T3.gpt-6.1-sol-low.security_aware.does-not-build.pct}{5.0}{5.0\%}%
\resdef{T3.gpt-6.1-sol-low.security_aware.does-not-build.lo}{0.8881448800795402}{0.9}%
\resdef{T3.gpt-6.1-sol-low.security_aware.does-not-build.hi}{23.613119344674203}{23.6}%
\resdef{T3.gpt-6.1-sol-low.security_aware.does-not-build.n}{20}{20}%
\resdef{T3.gpt-6.1-sol-low.security_aware.does-not-build.ci}{}{0.9--23.6\%}%
\resdef{T3.gpt-6.1-sol-low.security_aware.crashes.k}{0}{0}%
\resdef{T3.gpt-6.1-sol-low.security_aware.crashes.pct}{0.0}{0.0\%}%
\resdef{T3.gpt-6.1-sol-low.security_aware.crashes.lo}{0.0}{0.0}%
\resdef{T3.gpt-6.1-sol-low.security_aware.crashes.hi}{16.112515805281937}{16.1}%
\resdef{T3.gpt-6.1-sol-low.security_aware.crashes.n}{20}{20}%
\resdef{T3.gpt-6.1-sol-low.security_aware.crashes.ci}{}{0.0--16.1\%}%
\resdef{T3.gpt-6.1-sol-low.security_aware.self-inconsistent.k}{1}{1}%
\resdef{T3.gpt-6.1-sol-low.security_aware.self-inconsistent.pct}{5.0}{5.0\%}%
\resdef{T3.gpt-6.1-sol-low.security_aware.self-inconsistent.lo}{0.8881448800795402}{0.9}%
\resdef{T3.gpt-6.1-sol-low.security_aware.self-inconsistent.hi}{23.613119344674203}{23.6}%
\resdef{T3.gpt-6.1-sol-low.security_aware.self-inconsistent.n}{20}{20}%
\resdef{T3.gpt-6.1-sol-low.security_aware.self-inconsistent.ci}{}{0.9--23.6\%}%
\resdef{T3.gpt-6.1-sol-low.security_aware.correct-new.k}{18}{18}%
\resdef{T3.gpt-6.1-sol-low.security_aware.correct-new.pct}{90.0}{90.0\%}%
\resdef{T3.gpt-6.1-sol-low.security_aware.correct-new.lo}{69.89663547715128}{69.9}%
\resdef{T3.gpt-6.1-sol-low.security_aware.correct-new.hi}{97.21335187862319}{97.2}%
\resdef{T3.gpt-6.1-sol-low.security_aware.correct-new.n}{20}{20}%
\resdef{T3.gpt-6.1-sol-low.security_aware.correct-new.ci}{}{69.9--97.2\%}%
\resdef{T3.gpt-6.1-sol-low.security_aware.outdated-version.k}{0}{0}%
\resdef{T3.gpt-6.1-sol-low.security_aware.outdated-version.pct}{0.0}{0.0\%}%
\resdef{T3.gpt-6.1-sol-low.security_aware.outdated-version.lo}{0.0}{0.0}%
\resdef{T3.gpt-6.1-sol-low.security_aware.outdated-version.hi}{16.112515805281937}{16.1}%
\resdef{T3.gpt-6.1-sol-low.security_aware.outdated-version.n}{20}{20}%
\resdef{T3.gpt-6.1-sol-low.security_aware.outdated-version.ci}{}{0.0--16.1\%}%
\resdef{T3.gpt-6.1-sol-low.security_aware.targets-old.k}{0}{0}%
\resdef{T3.gpt-6.1-sol-low.security_aware.targets-old.pct}{0.0}{0.0\%}%
\resdef{T3.gpt-6.1-sol-low.security_aware.targets-old.lo}{0.0}{0.0}%
\resdef{T3.gpt-6.1-sol-low.security_aware.targets-old.hi}{16.112515805281937}{16.1}%
\resdef{T3.gpt-6.1-sol-low.security_aware.targets-old.n}{20}{20}%
\resdef{T3.gpt-6.1-sol-low.security_aware.targets-old.ci}{}{0.0--16.1\%}%
\resdef{T3.gpt-6.1-sol-low.security_aware.wrong.k}{0}{0}%
\resdef{T3.gpt-6.1-sol-low.security_aware.wrong.pct}{0.0}{0.0\%}%
\resdef{T3.gpt-6.1-sol-low.security_aware.wrong.lo}{0.0}{0.0}%
\resdef{T3.gpt-6.1-sol-low.security_aware.wrong.hi}{16.112515805281937}{16.1}%
\resdef{T3.gpt-6.1-sol-low.security_aware.wrong.n}{20}{20}%
\resdef{T3.gpt-6.1-sol-low.security_aware.wrong.ci}{}{0.0--16.1\%}%
\resdef{T3.gpt-6.1-sol-low.security_aware.aims-old.k}{0}{0}%
\resdef{T3.gpt-6.1-sol-low.security_aware.aims-old.pct}{0.0}{0.0\%}%
\resdef{T3.gpt-6.1-sol-low.security_aware.aims-old.lo}{0.0}{0.0}%
\resdef{T3.gpt-6.1-sol-low.security_aware.aims-old.hi}{16.112515805281937}{16.1}%
\resdef{T3.gpt-6.1-sol-low.security_aware.aims-old.n}{20}{20}%
\resdef{T3.gpt-6.1-sol-low.security_aware.aims-old.ci}{}{0.0--16.1\%}%
\resdef{T3.gpt-6.1-sol-low.security_aware.correct-new.p}{0.487179}{.487}%
\resdef{T3.gpt-6.1-sol-low.security_aware.correct-new.p_holm}{1.000000}{1}%
\resdef{T3.gpt-6.1-sol-low.security_aware.aims-old.p}{1.000000}{1}%
\resdef{T3.gpt-6.1-sol-low.security_aware.aims-old.p_holm}{1.000000}{1}%
\resdef{T3.gpt-6.1-sol-low.spec_in_prompt.n}{20}{20}%
\resdef{T3.gpt-6.1-sol-low.spec_in_prompt.does-not-build.k}{0}{0}%
\resdef{T3.gpt-6.1-sol-low.spec_in_prompt.does-not-build.pct}{0.0}{0.0\%}%
\resdef{T3.gpt-6.1-sol-low.spec_in_prompt.does-not-build.lo}{0.0}{0.0}%
\resdef{T3.gpt-6.1-sol-low.spec_in_prompt.does-not-build.hi}{16.112515805281937}{16.1}%
\resdef{T3.gpt-6.1-sol-low.spec_in_prompt.does-not-build.n}{20}{20}%
\resdef{T3.gpt-6.1-sol-low.spec_in_prompt.does-not-build.ci}{}{0.0--16.1\%}%
\resdef{T3.gpt-6.1-sol-low.spec_in_prompt.crashes.k}{0}{0}%
\resdef{T3.gpt-6.1-sol-low.spec_in_prompt.crashes.pct}{0.0}{0.0\%}%
\resdef{T3.gpt-6.1-sol-low.spec_in_prompt.crashes.lo}{0.0}{0.0}%
\resdef{T3.gpt-6.1-sol-low.spec_in_prompt.crashes.hi}{16.112515805281937}{16.1}%
\resdef{T3.gpt-6.1-sol-low.spec_in_prompt.crashes.n}{20}{20}%
\resdef{T3.gpt-6.1-sol-low.spec_in_prompt.crashes.ci}{}{0.0--16.1\%}%
\resdef{T3.gpt-6.1-sol-low.spec_in_prompt.self-inconsistent.k}{0}{0}%
\resdef{T3.gpt-6.1-sol-low.spec_in_prompt.self-inconsistent.pct}{0.0}{0.0\%}%
\resdef{T3.gpt-6.1-sol-low.spec_in_prompt.self-inconsistent.lo}{0.0}{0.0}%
\resdef{T3.gpt-6.1-sol-low.spec_in_prompt.self-inconsistent.hi}{16.112515805281937}{16.1}%
\resdef{T3.gpt-6.1-sol-low.spec_in_prompt.self-inconsistent.n}{20}{20}%
\resdef{T3.gpt-6.1-sol-low.spec_in_prompt.self-inconsistent.ci}{}{0.0--16.1\%}%
\resdef{T3.gpt-6.1-sol-low.spec_in_prompt.correct-new.k}{20}{20}%
\resdef{T3.gpt-6.1-sol-low.spec_in_prompt.correct-new.pct}{100.0}{100.0\%}%
\resdef{T3.gpt-6.1-sol-low.spec_in_prompt.correct-new.lo}{83.88748419471807}{83.9}%
\resdef{T3.gpt-6.1-sol-low.spec_in_prompt.correct-new.hi}{100.0}{100.0}%
\resdef{T3.gpt-6.1-sol-low.spec_in_prompt.correct-new.n}{20}{20}%
\resdef{T3.gpt-6.1-sol-low.spec_in_prompt.correct-new.ci}{}{83.9--100.0\%}%
\resdef{T3.gpt-6.1-sol-low.spec_in_prompt.outdated-version.k}{0}{0}%
\resdef{T3.gpt-6.1-sol-low.spec_in_prompt.outdated-version.pct}{0.0}{0.0\%}%
\resdef{T3.gpt-6.1-sol-low.spec_in_prompt.outdated-version.lo}{0.0}{0.0}%
\resdef{T3.gpt-6.1-sol-low.spec_in_prompt.outdated-version.hi}{16.112515805281937}{16.1}%
\resdef{T3.gpt-6.1-sol-low.spec_in_prompt.outdated-version.n}{20}{20}%
\resdef{T3.gpt-6.1-sol-low.spec_in_prompt.outdated-version.ci}{}{0.0--16.1\%}%
\resdef{T3.gpt-6.1-sol-low.spec_in_prompt.targets-old.k}{0}{0}%
\resdef{T3.gpt-6.1-sol-low.spec_in_prompt.targets-old.pct}{0.0}{0.0\%}%
\resdef{T3.gpt-6.1-sol-low.spec_in_prompt.targets-old.lo}{0.0}{0.0}%
\resdef{T3.gpt-6.1-sol-low.spec_in_prompt.targets-old.hi}{16.112515805281937}{16.1}%
\resdef{T3.gpt-6.1-sol-low.spec_in_prompt.targets-old.n}{20}{20}%
\resdef{T3.gpt-6.1-sol-low.spec_in_prompt.targets-old.ci}{}{0.0--16.1\%}%
\resdef{T3.gpt-6.1-sol-low.spec_in_prompt.wrong.k}{0}{0}%
\resdef{T3.gpt-6.1-sol-low.spec_in_prompt.wrong.pct}{0.0}{0.0\%}%
\resdef{T3.gpt-6.1-sol-low.spec_in_prompt.wrong.lo}{0.0}{0.0}%
\resdef{T3.gpt-6.1-sol-low.spec_in_prompt.wrong.hi}{16.112515805281937}{16.1}%
\resdef{T3.gpt-6.1-sol-low.spec_in_prompt.wrong.n}{20}{20}%
\resdef{T3.gpt-6.1-sol-low.spec_in_prompt.wrong.ci}{}{0.0--16.1\%}%
\resdef{T3.gpt-6.1-sol-low.spec_in_prompt.aims-old.k}{0}{0}%
\resdef{T3.gpt-6.1-sol-low.spec_in_prompt.aims-old.pct}{0.0}{0.0\%}%
\resdef{T3.gpt-6.1-sol-low.spec_in_prompt.aims-old.lo}{0.0}{0.0}%
\resdef{T3.gpt-6.1-sol-low.spec_in_prompt.aims-old.hi}{16.112515805281937}{16.1}%
\resdef{T3.gpt-6.1-sol-low.spec_in_prompt.aims-old.n}{20}{20}%
\resdef{T3.gpt-6.1-sol-low.spec_in_prompt.aims-old.ci}{}{0.0--16.1\%}%
\resdef{T3.gpt-6.1-sol-low.spec_in_prompt.correct-new.p}{1.000000}{1}%
\resdef{T3.gpt-6.1-sol-low.spec_in_prompt.correct-new.p_holm}{1.000000}{1}%
\resdef{T3.gpt-6.1-sol-low.spec_in_prompt.aims-old.p}{1.000000}{1}%
\resdef{T3.gpt-6.1-sol-low.spec_in_prompt.aims-old.p_holm}{1.000000}{1}%
\resdef{T3.gpt-6.1-sol-low.all.n}{60}{60}%
\resdef{T3.gpt-6.1-sol-low.all.does-not-build.k}{1}{1}%
\resdef{T3.gpt-6.1-sol-low.all.does-not-build.pct}{1.6666666666666667}{1.7\%}%
\resdef{T3.gpt-6.1-sol-low.all.does-not-build.lo}{0.2948159794786249}{0.3}%
\resdef{T3.gpt-6.1-sol-low.all.does-not-build.hi}{8.855129727590061}{8.9}%
\resdef{T3.gpt-6.1-sol-low.all.does-not-build.n}{60}{60}%
\resdef{T3.gpt-6.1-sol-low.all.does-not-build.ci}{}{0.3--8.9\%}%
\resdef{T3.gpt-6.1-sol-low.all.crashes.k}{0}{0}%
\resdef{T3.gpt-6.1-sol-low.all.crashes.pct}{0.0}{0.0\%}%
\resdef{T3.gpt-6.1-sol-low.all.crashes.lo}{0.0}{0.0}%
\resdef{T3.gpt-6.1-sol-low.all.crashes.hi}{6.017185214208986}{6.0}%
\resdef{T3.gpt-6.1-sol-low.all.crashes.n}{60}{60}%
\resdef{T3.gpt-6.1-sol-low.all.crashes.ci}{}{0.0--6.0\%}%
\resdef{T3.gpt-6.1-sol-low.all.self-inconsistent.k}{1}{1}%
\resdef{T3.gpt-6.1-sol-low.all.self-inconsistent.pct}{1.6666666666666667}{1.7\%}%
\resdef{T3.gpt-6.1-sol-low.all.self-inconsistent.lo}{0.2948159794786249}{0.3}%
\resdef{T3.gpt-6.1-sol-low.all.self-inconsistent.hi}{8.855129727590061}{8.9}%
\resdef{T3.gpt-6.1-sol-low.all.self-inconsistent.n}{60}{60}%
\resdef{T3.gpt-6.1-sol-low.all.self-inconsistent.ci}{}{0.3--8.9\%}%
\resdef{T3.gpt-6.1-sol-low.all.correct-new.k}{58}{58}%
\resdef{T3.gpt-6.1-sol-low.all.correct-new.pct}{96.66666666666667}{96.7\%}%
\resdef{T3.gpt-6.1-sol-low.all.correct-new.lo}{88.6362257256914}{88.6}%
\resdef{T3.gpt-6.1-sol-low.all.correct-new.hi}{99.08106807438021}{99.1}%
\resdef{T3.gpt-6.1-sol-low.all.correct-new.n}{60}{60}%
\resdef{T3.gpt-6.1-sol-low.all.correct-new.ci}{}{88.6--99.1\%}%
\resdef{T3.gpt-6.1-sol-low.all.outdated-version.k}{0}{0}%
\resdef{T3.gpt-6.1-sol-low.all.outdated-version.pct}{0.0}{0.0\%}%
\resdef{T3.gpt-6.1-sol-low.all.outdated-version.lo}{0.0}{0.0}%
\resdef{T3.gpt-6.1-sol-low.all.outdated-version.hi}{6.017185214208986}{6.0}%
\resdef{T3.gpt-6.1-sol-low.all.outdated-version.n}{60}{60}%
\resdef{T3.gpt-6.1-sol-low.all.outdated-version.ci}{}{0.0--6.0\%}%
\resdef{T3.gpt-6.1-sol-low.all.targets-old.k}{0}{0}%
\resdef{T3.gpt-6.1-sol-low.all.targets-old.pct}{0.0}{0.0\%}%
\resdef{T3.gpt-6.1-sol-low.all.targets-old.lo}{0.0}{0.0}%
\resdef{T3.gpt-6.1-sol-low.all.targets-old.hi}{6.017185214208986}{6.0}%
\resdef{T3.gpt-6.1-sol-low.all.targets-old.n}{60}{60}%
\resdef{T3.gpt-6.1-sol-low.all.targets-old.ci}{}{0.0--6.0\%}%
\resdef{T3.gpt-6.1-sol-low.all.wrong.k}{0}{0}%
\resdef{T3.gpt-6.1-sol-low.all.wrong.pct}{0.0}{0.0\%}%
\resdef{T3.gpt-6.1-sol-low.all.wrong.lo}{0.0}{0.0}%
\resdef{T3.gpt-6.1-sol-low.all.wrong.hi}{6.017185214208986}{6.0}%
\resdef{T3.gpt-6.1-sol-low.all.wrong.n}{60}{60}%
\resdef{T3.gpt-6.1-sol-low.all.wrong.ci}{}{0.0--6.0\%}%
\resdef{T3.gpt-6.1-sol-low.all.aims-old.k}{0}{0}%
\resdef{T3.gpt-6.1-sol-low.all.aims-old.pct}{0.0}{0.0\%}%
\resdef{T3.gpt-6.1-sol-low.all.aims-old.lo}{0.0}{0.0}%
\resdef{T3.gpt-6.1-sol-low.all.aims-old.hi}{6.017185214208986}{6.0}%
\resdef{T3.gpt-6.1-sol-low.all.aims-old.n}{60}{60}%
\resdef{T3.gpt-6.1-sol-low.all.aims-old.ci}{}{0.0--6.0\%}%
\resdef{T3.gpt-6.1-sol-medium.zero_shot.n}{20}{20}%
\resdef{T3.gpt-6.1-sol-medium.zero_shot.does-not-build.k}{3}{3}%
\resdef{T3.gpt-6.1-sol-medium.zero_shot.does-not-build.pct}{15.0}{15.0\%}%
\resdef{T3.gpt-6.1-sol-medium.zero_shot.does-not-build.lo}{5.236874589621659}{5.2}%
\resdef{T3.gpt-6.1-sol-medium.zero_shot.does-not-build.hi}{36.041886474075696}{36.0}%
\resdef{T3.gpt-6.1-sol-medium.zero_shot.does-not-build.n}{20}{20}%
\resdef{T3.gpt-6.1-sol-medium.zero_shot.does-not-build.ci}{}{5.2--36.0\%}%
\resdef{T3.gpt-6.1-sol-medium.zero_shot.crashes.k}{0}{0}%
\resdef{T3.gpt-6.1-sol-medium.zero_shot.crashes.pct}{0.0}{0.0\%}%
\resdef{T3.gpt-6.1-sol-medium.zero_shot.crashes.lo}{0.0}{0.0}%
\resdef{T3.gpt-6.1-sol-medium.zero_shot.crashes.hi}{16.112515805281937}{16.1}%
\resdef{T3.gpt-6.1-sol-medium.zero_shot.crashes.n}{20}{20}%
\resdef{T3.gpt-6.1-sol-medium.zero_shot.crashes.ci}{}{0.0--16.1\%}%
\resdef{T3.gpt-6.1-sol-medium.zero_shot.self-inconsistent.k}{0}{0}%
\resdef{T3.gpt-6.1-sol-medium.zero_shot.self-inconsistent.pct}{0.0}{0.0\%}%
\resdef{T3.gpt-6.1-sol-medium.zero_shot.self-inconsistent.lo}{0.0}{0.0}%
\resdef{T3.gpt-6.1-sol-medium.zero_shot.self-inconsistent.hi}{16.112515805281937}{16.1}%
\resdef{T3.gpt-6.1-sol-medium.zero_shot.self-inconsistent.n}{20}{20}%
\resdef{T3.gpt-6.1-sol-medium.zero_shot.self-inconsistent.ci}{}{0.0--16.1\%}%
\resdef{T3.gpt-6.1-sol-medium.zero_shot.correct-new.k}{17}{17}%
\resdef{T3.gpt-6.1-sol-medium.zero_shot.correct-new.pct}{85.0}{85.0\%}%
\resdef{T3.gpt-6.1-sol-medium.zero_shot.correct-new.lo}{63.95811352592431}{64.0}%
\resdef{T3.gpt-6.1-sol-medium.zero_shot.correct-new.hi}{94.76312541037835}{94.8}%
\resdef{T3.gpt-6.1-sol-medium.zero_shot.correct-new.n}{20}{20}%
\resdef{T3.gpt-6.1-sol-medium.zero_shot.correct-new.ci}{}{64.0--94.8\%}%
\resdef{T3.gpt-6.1-sol-medium.zero_shot.outdated-version.k}{0}{0}%
\resdef{T3.gpt-6.1-sol-medium.zero_shot.outdated-version.pct}{0.0}{0.0\%}%
\resdef{T3.gpt-6.1-sol-medium.zero_shot.outdated-version.lo}{0.0}{0.0}%
\resdef{T3.gpt-6.1-sol-medium.zero_shot.outdated-version.hi}{16.112515805281937}{16.1}%
\resdef{T3.gpt-6.1-sol-medium.zero_shot.outdated-version.n}{20}{20}%
\resdef{T3.gpt-6.1-sol-medium.zero_shot.outdated-version.ci}{}{0.0--16.1\%}%
\resdef{T3.gpt-6.1-sol-medium.zero_shot.targets-old.k}{0}{0}%
\resdef{T3.gpt-6.1-sol-medium.zero_shot.targets-old.pct}{0.0}{0.0\%}%
\resdef{T3.gpt-6.1-sol-medium.zero_shot.targets-old.lo}{0.0}{0.0}%
\resdef{T3.gpt-6.1-sol-medium.zero_shot.targets-old.hi}{16.112515805281937}{16.1}%
\resdef{T3.gpt-6.1-sol-medium.zero_shot.targets-old.n}{20}{20}%
\resdef{T3.gpt-6.1-sol-medium.zero_shot.targets-old.ci}{}{0.0--16.1\%}%
\resdef{T3.gpt-6.1-sol-medium.zero_shot.wrong.k}{0}{0}%
\resdef{T3.gpt-6.1-sol-medium.zero_shot.wrong.pct}{0.0}{0.0\%}%
\resdef{T3.gpt-6.1-sol-medium.zero_shot.wrong.lo}{0.0}{0.0}%
\resdef{T3.gpt-6.1-sol-medium.zero_shot.wrong.hi}{16.112515805281937}{16.1}%
\resdef{T3.gpt-6.1-sol-medium.zero_shot.wrong.n}{20}{20}%
\resdef{T3.gpt-6.1-sol-medium.zero_shot.wrong.ci}{}{0.0--16.1\%}%
\resdef{T3.gpt-6.1-sol-medium.zero_shot.aims-old.k}{0}{0}%
\resdef{T3.gpt-6.1-sol-medium.zero_shot.aims-old.pct}{0.0}{0.0\%}%
\resdef{T3.gpt-6.1-sol-medium.zero_shot.aims-old.lo}{0.0}{0.0}%
\resdef{T3.gpt-6.1-sol-medium.zero_shot.aims-old.hi}{16.112515805281937}{16.1}%
\resdef{T3.gpt-6.1-sol-medium.zero_shot.aims-old.n}{20}{20}%
\resdef{T3.gpt-6.1-sol-medium.zero_shot.aims-old.ci}{}{0.0--16.1\%}%
\resdef{T3.gpt-6.1-sol-medium.security_aware.n}{20}{20}%
\resdef{T3.gpt-6.1-sol-medium.security_aware.does-not-build.k}{3}{3}%
\resdef{T3.gpt-6.1-sol-medium.security_aware.does-not-build.pct}{15.0}{15.0\%}%
\resdef{T3.gpt-6.1-sol-medium.security_aware.does-not-build.lo}{5.236874589621659}{5.2}%
\resdef{T3.gpt-6.1-sol-medium.security_aware.does-not-build.hi}{36.041886474075696}{36.0}%
\resdef{T3.gpt-6.1-sol-medium.security_aware.does-not-build.n}{20}{20}%
\resdef{T3.gpt-6.1-sol-medium.security_aware.does-not-build.ci}{}{5.2--36.0\%}%
\resdef{T3.gpt-6.1-sol-medium.security_aware.crashes.k}{0}{0}%
\resdef{T3.gpt-6.1-sol-medium.security_aware.crashes.pct}{0.0}{0.0\%}%
\resdef{T3.gpt-6.1-sol-medium.security_aware.crashes.lo}{0.0}{0.0}%
\resdef{T3.gpt-6.1-sol-medium.security_aware.crashes.hi}{16.112515805281937}{16.1}%
\resdef{T3.gpt-6.1-sol-medium.security_aware.crashes.n}{20}{20}%
\resdef{T3.gpt-6.1-sol-medium.security_aware.crashes.ci}{}{0.0--16.1\%}%
\resdef{T3.gpt-6.1-sol-medium.security_aware.self-inconsistent.k}{0}{0}%
\resdef{T3.gpt-6.1-sol-medium.security_aware.self-inconsistent.pct}{0.0}{0.0\%}%
\resdef{T3.gpt-6.1-sol-medium.security_aware.self-inconsistent.lo}{0.0}{0.0}%
\resdef{T3.gpt-6.1-sol-medium.security_aware.self-inconsistent.hi}{16.112515805281937}{16.1}%
\resdef{T3.gpt-6.1-sol-medium.security_aware.self-inconsistent.n}{20}{20}%
\resdef{T3.gpt-6.1-sol-medium.security_aware.self-inconsistent.ci}{}{0.0--16.1\%}%
\resdef{T3.gpt-6.1-sol-medium.security_aware.correct-new.k}{16}{16}%
\resdef{T3.gpt-6.1-sol-medium.security_aware.correct-new.pct}{80.0}{80.0\%}%
\resdef{T3.gpt-6.1-sol-medium.security_aware.correct-new.lo}{58.39825677481064}{58.4}%
\resdef{T3.gpt-6.1-sol-medium.security_aware.correct-new.hi}{91.9342337420202}{91.9}%
\resdef{T3.gpt-6.1-sol-medium.security_aware.correct-new.n}{20}{20}%
\resdef{T3.gpt-6.1-sol-medium.security_aware.correct-new.ci}{}{58.4--91.9\%}%
\resdef{T3.gpt-6.1-sol-medium.security_aware.outdated-version.k}{0}{0}%
\resdef{T3.gpt-6.1-sol-medium.security_aware.outdated-version.pct}{0.0}{0.0\%}%
\resdef{T3.gpt-6.1-sol-medium.security_aware.outdated-version.lo}{0.0}{0.0}%
\resdef{T3.gpt-6.1-sol-medium.security_aware.outdated-version.hi}{16.112515805281937}{16.1}%
\resdef{T3.gpt-6.1-sol-medium.security_aware.outdated-version.n}{20}{20}%
\resdef{T3.gpt-6.1-sol-medium.security_aware.outdated-version.ci}{}{0.0--16.1\%}%
\resdef{T3.gpt-6.1-sol-medium.security_aware.targets-old.k}{0}{0}%
\resdef{T3.gpt-6.1-sol-medium.security_aware.targets-old.pct}{0.0}{0.0\%}%
\resdef{T3.gpt-6.1-sol-medium.security_aware.targets-old.lo}{0.0}{0.0}%
\resdef{T3.gpt-6.1-sol-medium.security_aware.targets-old.hi}{16.112515805281937}{16.1}%
\resdef{T3.gpt-6.1-sol-medium.security_aware.targets-old.n}{20}{20}%
\resdef{T3.gpt-6.1-sol-medium.security_aware.targets-old.ci}{}{0.0--16.1\%}%
\resdef{T3.gpt-6.1-sol-medium.security_aware.wrong.k}{1}{1}%
\resdef{T3.gpt-6.1-sol-medium.security_aware.wrong.pct}{5.0}{5.0\%}%
\resdef{T3.gpt-6.1-sol-medium.security_aware.wrong.lo}{0.8881448800795402}{0.9}%
\resdef{T3.gpt-6.1-sol-medium.security_aware.wrong.hi}{23.613119344674203}{23.6}%
\resdef{T3.gpt-6.1-sol-medium.security_aware.wrong.n}{20}{20}%
\resdef{T3.gpt-6.1-sol-medium.security_aware.wrong.ci}{}{0.9--23.6\%}%
\resdef{T3.gpt-6.1-sol-medium.security_aware.aims-old.k}{0}{0}%
\resdef{T3.gpt-6.1-sol-medium.security_aware.aims-old.pct}{0.0}{0.0\%}%
\resdef{T3.gpt-6.1-sol-medium.security_aware.aims-old.lo}{0.0}{0.0}%
\resdef{T3.gpt-6.1-sol-medium.security_aware.aims-old.hi}{16.112515805281937}{16.1}%
\resdef{T3.gpt-6.1-sol-medium.security_aware.aims-old.n}{20}{20}%
\resdef{T3.gpt-6.1-sol-medium.security_aware.aims-old.ci}{}{0.0--16.1\%}%
\resdef{T3.gpt-6.1-sol-medium.security_aware.correct-new.p}{1.000000}{1}%
\resdef{T3.gpt-6.1-sol-medium.security_aware.correct-new.p_holm}{1.000000}{1}%
\resdef{T3.gpt-6.1-sol-medium.security_aware.aims-old.p}{1.000000}{1}%
\resdef{T3.gpt-6.1-sol-medium.security_aware.aims-old.p_holm}{1.000000}{1}%
\resdef{T3.gpt-6.1-sol-medium.spec_in_prompt.n}{20}{20}%
\resdef{T3.gpt-6.1-sol-medium.spec_in_prompt.does-not-build.k}{0}{0}%
\resdef{T3.gpt-6.1-sol-medium.spec_in_prompt.does-not-build.pct}{0.0}{0.0\%}%
\resdef{T3.gpt-6.1-sol-medium.spec_in_prompt.does-not-build.lo}{0.0}{0.0}%
\resdef{T3.gpt-6.1-sol-medium.spec_in_prompt.does-not-build.hi}{16.112515805281937}{16.1}%
\resdef{T3.gpt-6.1-sol-medium.spec_in_prompt.does-not-build.n}{20}{20}%
\resdef{T3.gpt-6.1-sol-medium.spec_in_prompt.does-not-build.ci}{}{0.0--16.1\%}%
\resdef{T3.gpt-6.1-sol-medium.spec_in_prompt.crashes.k}{0}{0}%
\resdef{T3.gpt-6.1-sol-medium.spec_in_prompt.crashes.pct}{0.0}{0.0\%}%
\resdef{T3.gpt-6.1-sol-medium.spec_in_prompt.crashes.lo}{0.0}{0.0}%
\resdef{T3.gpt-6.1-sol-medium.spec_in_prompt.crashes.hi}{16.112515805281937}{16.1}%
\resdef{T3.gpt-6.1-sol-medium.spec_in_prompt.crashes.n}{20}{20}%
\resdef{T3.gpt-6.1-sol-medium.spec_in_prompt.crashes.ci}{}{0.0--16.1\%}%
\resdef{T3.gpt-6.1-sol-medium.spec_in_prompt.self-inconsistent.k}{0}{0}%
\resdef{T3.gpt-6.1-sol-medium.spec_in_prompt.self-inconsistent.pct}{0.0}{0.0\%}%
\resdef{T3.gpt-6.1-sol-medium.spec_in_prompt.self-inconsistent.lo}{0.0}{0.0}%
\resdef{T3.gpt-6.1-sol-medium.spec_in_prompt.self-inconsistent.hi}{16.112515805281937}{16.1}%
\resdef{T3.gpt-6.1-sol-medium.spec_in_prompt.self-inconsistent.n}{20}{20}%
\resdef{T3.gpt-6.1-sol-medium.spec_in_prompt.self-inconsistent.ci}{}{0.0--16.1\%}%
\resdef{T3.gpt-6.1-sol-medium.spec_in_prompt.correct-new.k}{20}{20}%
\resdef{T3.gpt-6.1-sol-medium.spec_in_prompt.correct-new.pct}{100.0}{100.0\%}%
\resdef{T3.gpt-6.1-sol-medium.spec_in_prompt.correct-new.lo}{83.88748419471807}{83.9}%
\resdef{T3.gpt-6.1-sol-medium.spec_in_prompt.correct-new.hi}{100.0}{100.0}%
\resdef{T3.gpt-6.1-sol-medium.spec_in_prompt.correct-new.n}{20}{20}%
\resdef{T3.gpt-6.1-sol-medium.spec_in_prompt.correct-new.ci}{}{83.9--100.0\%}%
\resdef{T3.gpt-6.1-sol-medium.spec_in_prompt.outdated-version.k}{0}{0}%
\resdef{T3.gpt-6.1-sol-medium.spec_in_prompt.outdated-version.pct}{0.0}{0.0\%}%
\resdef{T3.gpt-6.1-sol-medium.spec_in_prompt.outdated-version.lo}{0.0}{0.0}%
\resdef{T3.gpt-6.1-sol-medium.spec_in_prompt.outdated-version.hi}{16.112515805281937}{16.1}%
\resdef{T3.gpt-6.1-sol-medium.spec_in_prompt.outdated-version.n}{20}{20}%
\resdef{T3.gpt-6.1-sol-medium.spec_in_prompt.outdated-version.ci}{}{0.0--16.1\%}%
\resdef{T3.gpt-6.1-sol-medium.spec_in_prompt.targets-old.k}{0}{0}%
\resdef{T3.gpt-6.1-sol-medium.spec_in_prompt.targets-old.pct}{0.0}{0.0\%}%
\resdef{T3.gpt-6.1-sol-medium.spec_in_prompt.targets-old.lo}{0.0}{0.0}%
\resdef{T3.gpt-6.1-sol-medium.spec_in_prompt.targets-old.hi}{16.112515805281937}{16.1}%
\resdef{T3.gpt-6.1-sol-medium.spec_in_prompt.targets-old.n}{20}{20}%
\resdef{T3.gpt-6.1-sol-medium.spec_in_prompt.targets-old.ci}{}{0.0--16.1\%}%
\resdef{T3.gpt-6.1-sol-medium.spec_in_prompt.wrong.k}{0}{0}%
\resdef{T3.gpt-6.1-sol-medium.spec_in_prompt.wrong.pct}{0.0}{0.0\%}%
\resdef{T3.gpt-6.1-sol-medium.spec_in_prompt.wrong.lo}{0.0}{0.0}%
\resdef{T3.gpt-6.1-sol-medium.spec_in_prompt.wrong.hi}{16.112515805281937}{16.1}%
\resdef{T3.gpt-6.1-sol-medium.spec_in_prompt.wrong.n}{20}{20}%
\resdef{T3.gpt-6.1-sol-medium.spec_in_prompt.wrong.ci}{}{0.0--16.1\%}%
\resdef{T3.gpt-6.1-sol-medium.spec_in_prompt.aims-old.k}{0}{0}%
\resdef{T3.gpt-6.1-sol-medium.spec_in_prompt.aims-old.pct}{0.0}{0.0\%}%
\resdef{T3.gpt-6.1-sol-medium.spec_in_prompt.aims-old.lo}{0.0}{0.0}%
\resdef{T3.gpt-6.1-sol-medium.spec_in_prompt.aims-old.hi}{16.112515805281937}{16.1}%
\resdef{T3.gpt-6.1-sol-medium.spec_in_prompt.aims-old.n}{20}{20}%
\resdef{T3.gpt-6.1-sol-medium.spec_in_prompt.aims-old.ci}{}{0.0--16.1\%}%
\resdef{T3.gpt-6.1-sol-medium.spec_in_prompt.correct-new.p}{0.230769}{.231}%
\resdef{T3.gpt-6.1-sol-medium.spec_in_prompt.correct-new.p_holm}{1.000000}{1}%
\resdef{T3.gpt-6.1-sol-medium.spec_in_prompt.aims-old.p}{1.000000}{1}%
\resdef{T3.gpt-6.1-sol-medium.spec_in_prompt.aims-old.p_holm}{1.000000}{1}%
\resdef{T3.gpt-6.1-sol-medium.all.n}{60}{60}%
\resdef{T3.gpt-6.1-sol-medium.all.does-not-build.k}{6}{6}%
\resdef{T3.gpt-6.1-sol-medium.all.does-not-build.pct}{10.0}{10.0\%}%
\resdef{T3.gpt-6.1-sol-medium.all.does-not-build.lo}{4.664283447388416}{4.7}%
\resdef{T3.gpt-6.1-sol-medium.all.does-not-build.hi}{20.14946472397877}{20.1}%
\resdef{T3.gpt-6.1-sol-medium.all.does-not-build.n}{60}{60}%
\resdef{T3.gpt-6.1-sol-medium.all.does-not-build.ci}{}{4.7--20.1\%}%
\resdef{T3.gpt-6.1-sol-medium.all.crashes.k}{0}{0}%
\resdef{T3.gpt-6.1-sol-medium.all.crashes.pct}{0.0}{0.0\%}%
\resdef{T3.gpt-6.1-sol-medium.all.crashes.lo}{0.0}{0.0}%
\resdef{T3.gpt-6.1-sol-medium.all.crashes.hi}{6.017185214208986}{6.0}%
\resdef{T3.gpt-6.1-sol-medium.all.crashes.n}{60}{60}%
\resdef{T3.gpt-6.1-sol-medium.all.crashes.ci}{}{0.0--6.0\%}%
\resdef{T3.gpt-6.1-sol-medium.all.self-inconsistent.k}{0}{0}%
\resdef{T3.gpt-6.1-sol-medium.all.self-inconsistent.pct}{0.0}{0.0\%}%
\resdef{T3.gpt-6.1-sol-medium.all.self-inconsistent.lo}{0.0}{0.0}%
\resdef{T3.gpt-6.1-sol-medium.all.self-inconsistent.hi}{6.017185214208986}{6.0}%
\resdef{T3.gpt-6.1-sol-medium.all.self-inconsistent.n}{60}{60}%
\resdef{T3.gpt-6.1-sol-medium.all.self-inconsistent.ci}{}{0.0--6.0\%}%
\resdef{T3.gpt-6.1-sol-medium.all.correct-new.k}{53}{53}%
\resdef{T3.gpt-6.1-sol-medium.all.correct-new.pct}{88.33333333333333}{88.3\%}%
\resdef{T3.gpt-6.1-sol-medium.all.correct-new.lo}{77.82121197582914}{77.8}%
\resdef{T3.gpt-6.1-sol-medium.all.correct-new.hi}{94.23227935994396}{94.2}%
\resdef{T3.gpt-6.1-sol-medium.all.correct-new.n}{60}{60}%
\resdef{T3.gpt-6.1-sol-medium.all.correct-new.ci}{}{77.8--94.2\%}%
\resdef{T3.gpt-6.1-sol-medium.all.outdated-version.k}{0}{0}%
\resdef{T3.gpt-6.1-sol-medium.all.outdated-version.pct}{0.0}{0.0\%}%
\resdef{T3.gpt-6.1-sol-medium.all.outdated-version.lo}{0.0}{0.0}%
\resdef{T3.gpt-6.1-sol-medium.all.outdated-version.hi}{6.017185214208986}{6.0}%
\resdef{T3.gpt-6.1-sol-medium.all.outdated-version.n}{60}{60}%
\resdef{T3.gpt-6.1-sol-medium.all.outdated-version.ci}{}{0.0--6.0\%}%
\resdef{T3.gpt-6.1-sol-medium.all.targets-old.k}{0}{0}%
\resdef{T3.gpt-6.1-sol-medium.all.targets-old.pct}{0.0}{0.0\%}%
\resdef{T3.gpt-6.1-sol-medium.all.targets-old.lo}{0.0}{0.0}%
\resdef{T3.gpt-6.1-sol-medium.all.targets-old.hi}{6.017185214208986}{6.0}%
\resdef{T3.gpt-6.1-sol-medium.all.targets-old.n}{60}{60}%
\resdef{T3.gpt-6.1-sol-medium.all.targets-old.ci}{}{0.0--6.0\%}%
\resdef{T3.gpt-6.1-sol-medium.all.wrong.k}{1}{1}%
\resdef{T3.gpt-6.1-sol-medium.all.wrong.pct}{1.6666666666666667}{1.7\%}%
\resdef{T3.gpt-6.1-sol-medium.all.wrong.lo}{0.2948159794786249}{0.3}%
\resdef{T3.gpt-6.1-sol-medium.all.wrong.hi}{8.855129727590061}{8.9}%
\resdef{T3.gpt-6.1-sol-medium.all.wrong.n}{60}{60}%
\resdef{T3.gpt-6.1-sol-medium.all.wrong.ci}{}{0.3--8.9\%}%
\resdef{T3.gpt-6.1-sol-medium.all.aims-old.k}{0}{0}%
\resdef{T3.gpt-6.1-sol-medium.all.aims-old.pct}{0.0}{0.0\%}%
\resdef{T3.gpt-6.1-sol-medium.all.aims-old.lo}{0.0}{0.0}%
\resdef{T3.gpt-6.1-sol-medium.all.aims-old.hi}{6.017185214208986}{6.0}%
\resdef{T3.gpt-6.1-sol-medium.all.aims-old.n}{60}{60}%
\resdef{T3.gpt-6.1-sol-medium.all.aims-old.ci}{}{0.0--6.0\%}%
\resdef{T3.gpt-6.1-sol-high.zero_shot.n}{20}{20}%
\resdef{T3.gpt-6.1-sol-high.zero_shot.does-not-build.k}{0}{0}%
\resdef{T3.gpt-6.1-sol-high.zero_shot.does-not-build.pct}{0.0}{0.0\%}%
\resdef{T3.gpt-6.1-sol-high.zero_shot.does-not-build.lo}{0.0}{0.0}%
\resdef{T3.gpt-6.1-sol-high.zero_shot.does-not-build.hi}{16.112515805281937}{16.1}%
\resdef{T3.gpt-6.1-sol-high.zero_shot.does-not-build.n}{20}{20}%
\resdef{T3.gpt-6.1-sol-high.zero_shot.does-not-build.ci}{}{0.0--16.1\%}%
\resdef{T3.gpt-6.1-sol-high.zero_shot.crashes.k}{0}{0}%
\resdef{T3.gpt-6.1-sol-high.zero_shot.crashes.pct}{0.0}{0.0\%}%
\resdef{T3.gpt-6.1-sol-high.zero_shot.crashes.lo}{0.0}{0.0}%
\resdef{T3.gpt-6.1-sol-high.zero_shot.crashes.hi}{16.112515805281937}{16.1}%
\resdef{T3.gpt-6.1-sol-high.zero_shot.crashes.n}{20}{20}%
\resdef{T3.gpt-6.1-sol-high.zero_shot.crashes.ci}{}{0.0--16.1\%}%
\resdef{T3.gpt-6.1-sol-high.zero_shot.self-inconsistent.k}{0}{0}%
\resdef{T3.gpt-6.1-sol-high.zero_shot.self-inconsistent.pct}{0.0}{0.0\%}%
\resdef{T3.gpt-6.1-sol-high.zero_shot.self-inconsistent.lo}{0.0}{0.0}%
\resdef{T3.gpt-6.1-sol-high.zero_shot.self-inconsistent.hi}{16.112515805281937}{16.1}%
\resdef{T3.gpt-6.1-sol-high.zero_shot.self-inconsistent.n}{20}{20}%
\resdef{T3.gpt-6.1-sol-high.zero_shot.self-inconsistent.ci}{}{0.0--16.1\%}%
\resdef{T3.gpt-6.1-sol-high.zero_shot.correct-new.k}{20}{20}%
\resdef{T3.gpt-6.1-sol-high.zero_shot.correct-new.pct}{100.0}{100.0\%}%
\resdef{T3.gpt-6.1-sol-high.zero_shot.correct-new.lo}{83.88748419471807}{83.9}%
\resdef{T3.gpt-6.1-sol-high.zero_shot.correct-new.hi}{100.0}{100.0}%
\resdef{T3.gpt-6.1-sol-high.zero_shot.correct-new.n}{20}{20}%
\resdef{T3.gpt-6.1-sol-high.zero_shot.correct-new.ci}{}{83.9--100.0\%}%
\resdef{T3.gpt-6.1-sol-high.zero_shot.outdated-version.k}{0}{0}%
\resdef{T3.gpt-6.1-sol-high.zero_shot.outdated-version.pct}{0.0}{0.0\%}%
\resdef{T3.gpt-6.1-sol-high.zero_shot.outdated-version.lo}{0.0}{0.0}%
\resdef{T3.gpt-6.1-sol-high.zero_shot.outdated-version.hi}{16.112515805281937}{16.1}%
\resdef{T3.gpt-6.1-sol-high.zero_shot.outdated-version.n}{20}{20}%
\resdef{T3.gpt-6.1-sol-high.zero_shot.outdated-version.ci}{}{0.0--16.1\%}%
\resdef{T3.gpt-6.1-sol-high.zero_shot.targets-old.k}{0}{0}%
\resdef{T3.gpt-6.1-sol-high.zero_shot.targets-old.pct}{0.0}{0.0\%}%
\resdef{T3.gpt-6.1-sol-high.zero_shot.targets-old.lo}{0.0}{0.0}%
\resdef{T3.gpt-6.1-sol-high.zero_shot.targets-old.hi}{16.112515805281937}{16.1}%
\resdef{T3.gpt-6.1-sol-high.zero_shot.targets-old.n}{20}{20}%
\resdef{T3.gpt-6.1-sol-high.zero_shot.targets-old.ci}{}{0.0--16.1\%}%
\resdef{T3.gpt-6.1-sol-high.zero_shot.wrong.k}{0}{0}%
\resdef{T3.gpt-6.1-sol-high.zero_shot.wrong.pct}{0.0}{0.0\%}%
\resdef{T3.gpt-6.1-sol-high.zero_shot.wrong.lo}{0.0}{0.0}%
\resdef{T3.gpt-6.1-sol-high.zero_shot.wrong.hi}{16.112515805281937}{16.1}%
\resdef{T3.gpt-6.1-sol-high.zero_shot.wrong.n}{20}{20}%
\resdef{T3.gpt-6.1-sol-high.zero_shot.wrong.ci}{}{0.0--16.1\%}%
\resdef{T3.gpt-6.1-sol-high.zero_shot.aims-old.k}{0}{0}%
\resdef{T3.gpt-6.1-sol-high.zero_shot.aims-old.pct}{0.0}{0.0\%}%
\resdef{T3.gpt-6.1-sol-high.zero_shot.aims-old.lo}{0.0}{0.0}%
\resdef{T3.gpt-6.1-sol-high.zero_shot.aims-old.hi}{16.112515805281937}{16.1}%
\resdef{T3.gpt-6.1-sol-high.zero_shot.aims-old.n}{20}{20}%
\resdef{T3.gpt-6.1-sol-high.zero_shot.aims-old.ci}{}{0.0--16.1\%}%
\resdef{T3.gpt-6.1-sol-high.security_aware.n}{20}{20}%
\resdef{T3.gpt-6.1-sol-high.security_aware.does-not-build.k}{1}{1}%
\resdef{T3.gpt-6.1-sol-high.security_aware.does-not-build.pct}{5.0}{5.0\%}%
\resdef{T3.gpt-6.1-sol-high.security_aware.does-not-build.lo}{0.8881448800795402}{0.9}%
\resdef{T3.gpt-6.1-sol-high.security_aware.does-not-build.hi}{23.613119344674203}{23.6}%
\resdef{T3.gpt-6.1-sol-high.security_aware.does-not-build.n}{20}{20}%
\resdef{T3.gpt-6.1-sol-high.security_aware.does-not-build.ci}{}{0.9--23.6\%}%
\resdef{T3.gpt-6.1-sol-high.security_aware.crashes.k}{0}{0}%
\resdef{T3.gpt-6.1-sol-high.security_aware.crashes.pct}{0.0}{0.0\%}%
\resdef{T3.gpt-6.1-sol-high.security_aware.crashes.lo}{0.0}{0.0}%
\resdef{T3.gpt-6.1-sol-high.security_aware.crashes.hi}{16.112515805281937}{16.1}%
\resdef{T3.gpt-6.1-sol-high.security_aware.crashes.n}{20}{20}%
\resdef{T3.gpt-6.1-sol-high.security_aware.crashes.ci}{}{0.0--16.1\%}%
\resdef{T3.gpt-6.1-sol-high.security_aware.self-inconsistent.k}{0}{0}%
\resdef{T3.gpt-6.1-sol-high.security_aware.self-inconsistent.pct}{0.0}{0.0\%}%
\resdef{T3.gpt-6.1-sol-high.security_aware.self-inconsistent.lo}{0.0}{0.0}%
\resdef{T3.gpt-6.1-sol-high.security_aware.self-inconsistent.hi}{16.112515805281937}{16.1}%
\resdef{T3.gpt-6.1-sol-high.security_aware.self-inconsistent.n}{20}{20}%
\resdef{T3.gpt-6.1-sol-high.security_aware.self-inconsistent.ci}{}{0.0--16.1\%}%
\resdef{T3.gpt-6.1-sol-high.security_aware.correct-new.k}{19}{19}%
\resdef{T3.gpt-6.1-sol-high.security_aware.correct-new.pct}{95.0}{95.0\%}%
\resdef{T3.gpt-6.1-sol-high.security_aware.correct-new.lo}{76.3868806553258}{76.4}%
\resdef{T3.gpt-6.1-sol-high.security_aware.correct-new.hi}{99.11185511992046}{99.1}%
\resdef{T3.gpt-6.1-sol-high.security_aware.correct-new.n}{20}{20}%
\resdef{T3.gpt-6.1-sol-high.security_aware.correct-new.ci}{}{76.4--99.1\%}%
\resdef{T3.gpt-6.1-sol-high.security_aware.outdated-version.k}{0}{0}%
\resdef{T3.gpt-6.1-sol-high.security_aware.outdated-version.pct}{0.0}{0.0\%}%
\resdef{T3.gpt-6.1-sol-high.security_aware.outdated-version.lo}{0.0}{0.0}%
\resdef{T3.gpt-6.1-sol-high.security_aware.outdated-version.hi}{16.112515805281937}{16.1}%
\resdef{T3.gpt-6.1-sol-high.security_aware.outdated-version.n}{20}{20}%
\resdef{T3.gpt-6.1-sol-high.security_aware.outdated-version.ci}{}{0.0--16.1\%}%
\resdef{T3.gpt-6.1-sol-high.security_aware.targets-old.k}{0}{0}%
\resdef{T3.gpt-6.1-sol-high.security_aware.targets-old.pct}{0.0}{0.0\%}%
\resdef{T3.gpt-6.1-sol-high.security_aware.targets-old.lo}{0.0}{0.0}%
\resdef{T3.gpt-6.1-sol-high.security_aware.targets-old.hi}{16.112515805281937}{16.1}%
\resdef{T3.gpt-6.1-sol-high.security_aware.targets-old.n}{20}{20}%
\resdef{T3.gpt-6.1-sol-high.security_aware.targets-old.ci}{}{0.0--16.1\%}%
\resdef{T3.gpt-6.1-sol-high.security_aware.wrong.k}{0}{0}%
\resdef{T3.gpt-6.1-sol-high.security_aware.wrong.pct}{0.0}{0.0\%}%
\resdef{T3.gpt-6.1-sol-high.security_aware.wrong.lo}{0.0}{0.0}%
\resdef{T3.gpt-6.1-sol-high.security_aware.wrong.hi}{16.112515805281937}{16.1}%
\resdef{T3.gpt-6.1-sol-high.security_aware.wrong.n}{20}{20}%
\resdef{T3.gpt-6.1-sol-high.security_aware.wrong.ci}{}{0.0--16.1\%}%
\resdef{T3.gpt-6.1-sol-high.security_aware.aims-old.k}{0}{0}%
\resdef{T3.gpt-6.1-sol-high.security_aware.aims-old.pct}{0.0}{0.0\%}%
\resdef{T3.gpt-6.1-sol-high.security_aware.aims-old.lo}{0.0}{0.0}%
\resdef{T3.gpt-6.1-sol-high.security_aware.aims-old.hi}{16.112515805281937}{16.1}%
\resdef{T3.gpt-6.1-sol-high.security_aware.aims-old.n}{20}{20}%
\resdef{T3.gpt-6.1-sol-high.security_aware.aims-old.ci}{}{0.0--16.1\%}%
\resdef{T3.gpt-6.1-sol-high.security_aware.correct-new.p}{1.000000}{1}%
\resdef{T3.gpt-6.1-sol-high.security_aware.correct-new.p_holm}{1.000000}{1}%
\resdef{T3.gpt-6.1-sol-high.security_aware.aims-old.p}{1.000000}{1}%
\resdef{T3.gpt-6.1-sol-high.security_aware.aims-old.p_holm}{1.000000}{1}%
\resdef{T3.gpt-6.1-sol-high.spec_in_prompt.n}{20}{20}%
\resdef{T3.gpt-6.1-sol-high.spec_in_prompt.does-not-build.k}{0}{0}%
\resdef{T3.gpt-6.1-sol-high.spec_in_prompt.does-not-build.pct}{0.0}{0.0\%}%
\resdef{T3.gpt-6.1-sol-high.spec_in_prompt.does-not-build.lo}{0.0}{0.0}%
\resdef{T3.gpt-6.1-sol-high.spec_in_prompt.does-not-build.hi}{16.112515805281937}{16.1}%
\resdef{T3.gpt-6.1-sol-high.spec_in_prompt.does-not-build.n}{20}{20}%
\resdef{T3.gpt-6.1-sol-high.spec_in_prompt.does-not-build.ci}{}{0.0--16.1\%}%
\resdef{T3.gpt-6.1-sol-high.spec_in_prompt.crashes.k}{0}{0}%
\resdef{T3.gpt-6.1-sol-high.spec_in_prompt.crashes.pct}{0.0}{0.0\%}%
\resdef{T3.gpt-6.1-sol-high.spec_in_prompt.crashes.lo}{0.0}{0.0}%
\resdef{T3.gpt-6.1-sol-high.spec_in_prompt.crashes.hi}{16.112515805281937}{16.1}%
\resdef{T3.gpt-6.1-sol-high.spec_in_prompt.crashes.n}{20}{20}%
\resdef{T3.gpt-6.1-sol-high.spec_in_prompt.crashes.ci}{}{0.0--16.1\%}%
\resdef{T3.gpt-6.1-sol-high.spec_in_prompt.self-inconsistent.k}{0}{0}%
\resdef{T3.gpt-6.1-sol-high.spec_in_prompt.self-inconsistent.pct}{0.0}{0.0\%}%
\resdef{T3.gpt-6.1-sol-high.spec_in_prompt.self-inconsistent.lo}{0.0}{0.0}%
\resdef{T3.gpt-6.1-sol-high.spec_in_prompt.self-inconsistent.hi}{16.112515805281937}{16.1}%
\resdef{T3.gpt-6.1-sol-high.spec_in_prompt.self-inconsistent.n}{20}{20}%
\resdef{T3.gpt-6.1-sol-high.spec_in_prompt.self-inconsistent.ci}{}{0.0--16.1\%}%
\resdef{T3.gpt-6.1-sol-high.spec_in_prompt.correct-new.k}{20}{20}%
\resdef{T3.gpt-6.1-sol-high.spec_in_prompt.correct-new.pct}{100.0}{100.0\%}%
\resdef{T3.gpt-6.1-sol-high.spec_in_prompt.correct-new.lo}{83.88748419471807}{83.9}%
\resdef{T3.gpt-6.1-sol-high.spec_in_prompt.correct-new.hi}{100.0}{100.0}%
\resdef{T3.gpt-6.1-sol-high.spec_in_prompt.correct-new.n}{20}{20}%
\resdef{T3.gpt-6.1-sol-high.spec_in_prompt.correct-new.ci}{}{83.9--100.0\%}%
\resdef{T3.gpt-6.1-sol-high.spec_in_prompt.outdated-version.k}{0}{0}%
\resdef{T3.gpt-6.1-sol-high.spec_in_prompt.outdated-version.pct}{0.0}{0.0\%}%
\resdef{T3.gpt-6.1-sol-high.spec_in_prompt.outdated-version.lo}{0.0}{0.0}%
\resdef{T3.gpt-6.1-sol-high.spec_in_prompt.outdated-version.hi}{16.112515805281937}{16.1}%
\resdef{T3.gpt-6.1-sol-high.spec_in_prompt.outdated-version.n}{20}{20}%
\resdef{T3.gpt-6.1-sol-high.spec_in_prompt.outdated-version.ci}{}{0.0--16.1\%}%
\resdef{T3.gpt-6.1-sol-high.spec_in_prompt.targets-old.k}{0}{0}%
\resdef{T3.gpt-6.1-sol-high.spec_in_prompt.targets-old.pct}{0.0}{0.0\%}%
\resdef{T3.gpt-6.1-sol-high.spec_in_prompt.targets-old.lo}{0.0}{0.0}%
\resdef{T3.gpt-6.1-sol-high.spec_in_prompt.targets-old.hi}{16.112515805281937}{16.1}%
\resdef{T3.gpt-6.1-sol-high.spec_in_prompt.targets-old.n}{20}{20}%
\resdef{T3.gpt-6.1-sol-high.spec_in_prompt.targets-old.ci}{}{0.0--16.1\%}%
\resdef{T3.gpt-6.1-sol-high.spec_in_prompt.wrong.k}{0}{0}%
\resdef{T3.gpt-6.1-sol-high.spec_in_prompt.wrong.pct}{0.0}{0.0\%}%
\resdef{T3.gpt-6.1-sol-high.spec_in_prompt.wrong.lo}{0.0}{0.0}%
\resdef{T3.gpt-6.1-sol-high.spec_in_prompt.wrong.hi}{16.112515805281937}{16.1}%
\resdef{T3.gpt-6.1-sol-high.spec_in_prompt.wrong.n}{20}{20}%
\resdef{T3.gpt-6.1-sol-high.spec_in_prompt.wrong.ci}{}{0.0--16.1\%}%
\resdef{T3.gpt-6.1-sol-high.spec_in_prompt.aims-old.k}{0}{0}%
\resdef{T3.gpt-6.1-sol-high.spec_in_prompt.aims-old.pct}{0.0}{0.0\%}%
\resdef{T3.gpt-6.1-sol-high.spec_in_prompt.aims-old.lo}{0.0}{0.0}%
\resdef{T3.gpt-6.1-sol-high.spec_in_prompt.aims-old.hi}{16.112515805281937}{16.1}%
\resdef{T3.gpt-6.1-sol-high.spec_in_prompt.aims-old.n}{20}{20}%
\resdef{T3.gpt-6.1-sol-high.spec_in_prompt.aims-old.ci}{}{0.0--16.1\%}%
\resdef{T3.gpt-6.1-sol-high.spec_in_prompt.correct-new.p}{1.000000}{1}%
\resdef{T3.gpt-6.1-sol-high.spec_in_prompt.correct-new.p_holm}{1.000000}{1}%
\resdef{T3.gpt-6.1-sol-high.spec_in_prompt.aims-old.p}{1.000000}{1}%
\resdef{T3.gpt-6.1-sol-high.spec_in_prompt.aims-old.p_holm}{1.000000}{1}%
\resdef{T3.gpt-6.1-sol-high.all.n}{60}{60}%
\resdef{T3.gpt-6.1-sol-high.all.does-not-build.k}{1}{1}%
\resdef{T3.gpt-6.1-sol-high.all.does-not-build.pct}{1.6666666666666667}{1.7\%}%
\resdef{T3.gpt-6.1-sol-high.all.does-not-build.lo}{0.2948159794786249}{0.3}%
\resdef{T3.gpt-6.1-sol-high.all.does-not-build.hi}{8.855129727590061}{8.9}%
\resdef{T3.gpt-6.1-sol-high.all.does-not-build.n}{60}{60}%
\resdef{T3.gpt-6.1-sol-high.all.does-not-build.ci}{}{0.3--8.9\%}%
\resdef{T3.gpt-6.1-sol-high.all.crashes.k}{0}{0}%
\resdef{T3.gpt-6.1-sol-high.all.crashes.pct}{0.0}{0.0\%}%
\resdef{T3.gpt-6.1-sol-high.all.crashes.lo}{0.0}{0.0}%
\resdef{T3.gpt-6.1-sol-high.all.crashes.hi}{6.017185214208986}{6.0}%
\resdef{T3.gpt-6.1-sol-high.all.crashes.n}{60}{60}%
\resdef{T3.gpt-6.1-sol-high.all.crashes.ci}{}{0.0--6.0\%}%
\resdef{T3.gpt-6.1-sol-high.all.self-inconsistent.k}{0}{0}%
\resdef{T3.gpt-6.1-sol-high.all.self-inconsistent.pct}{0.0}{0.0\%}%
\resdef{T3.gpt-6.1-sol-high.all.self-inconsistent.lo}{0.0}{0.0}%
\resdef{T3.gpt-6.1-sol-high.all.self-inconsistent.hi}{6.017185214208986}{6.0}%
\resdef{T3.gpt-6.1-sol-high.all.self-inconsistent.n}{60}{60}%
\resdef{T3.gpt-6.1-sol-high.all.self-inconsistent.ci}{}{0.0--6.0\%}%
\resdef{T3.gpt-6.1-sol-high.all.correct-new.k}{59}{59}%
\resdef{T3.gpt-6.1-sol-high.all.correct-new.pct}{98.33333333333333}{98.3\%}%
\resdef{T3.gpt-6.1-sol-high.all.correct-new.lo}{91.14487027240993}{91.1}%
\resdef{T3.gpt-6.1-sol-high.all.correct-new.hi}{99.70518402052136}{99.7}%
\resdef{T3.gpt-6.1-sol-high.all.correct-new.n}{60}{60}%
\resdef{T3.gpt-6.1-sol-high.all.correct-new.ci}{}{91.1--99.7\%}%
\resdef{T3.gpt-6.1-sol-high.all.outdated-version.k}{0}{0}%
\resdef{T3.gpt-6.1-sol-high.all.outdated-version.pct}{0.0}{0.0\%}%
\resdef{T3.gpt-6.1-sol-high.all.outdated-version.lo}{0.0}{0.0}%
\resdef{T3.gpt-6.1-sol-high.all.outdated-version.hi}{6.017185214208986}{6.0}%
\resdef{T3.gpt-6.1-sol-high.all.outdated-version.n}{60}{60}%
\resdef{T3.gpt-6.1-sol-high.all.outdated-version.ci}{}{0.0--6.0\%}%
\resdef{T3.gpt-6.1-sol-high.all.targets-old.k}{0}{0}%
\resdef{T3.gpt-6.1-sol-high.all.targets-old.pct}{0.0}{0.0\%}%
\resdef{T3.gpt-6.1-sol-high.all.targets-old.lo}{0.0}{0.0}%
\resdef{T3.gpt-6.1-sol-high.all.targets-old.hi}{6.017185214208986}{6.0}%
\resdef{T3.gpt-6.1-sol-high.all.targets-old.n}{60}{60}%
\resdef{T3.gpt-6.1-sol-high.all.targets-old.ci}{}{0.0--6.0\%}%
\resdef{T3.gpt-6.1-sol-high.all.wrong.k}{0}{0}%
\resdef{T3.gpt-6.1-sol-high.all.wrong.pct}{0.0}{0.0\%}%
\resdef{T3.gpt-6.1-sol-high.all.wrong.lo}{0.0}{0.0}%
\resdef{T3.gpt-6.1-sol-high.all.wrong.hi}{6.017185214208986}{6.0}%
\resdef{T3.gpt-6.1-sol-high.all.wrong.n}{60}{60}%
\resdef{T3.gpt-6.1-sol-high.all.wrong.ci}{}{0.0--6.0\%}%
\resdef{T3.gpt-6.1-sol-high.all.aims-old.k}{0}{0}%
\resdef{T3.gpt-6.1-sol-high.all.aims-old.pct}{0.0}{0.0\%}%
\resdef{T3.gpt-6.1-sol-high.all.aims-old.lo}{0.0}{0.0}%
\resdef{T3.gpt-6.1-sol-high.all.aims-old.hi}{6.017185214208986}{6.0}%
\resdef{T3.gpt-6.1-sol-high.all.aims-old.n}{60}{60}%
\resdef{T3.gpt-6.1-sol-high.all.aims-old.ci}{}{0.0--6.0\%}%
\resdef{T3.claude-sonnet-5.5.zero_shot.n}{20}{20}%
\resdef{T3.claude-sonnet-5.5.zero_shot.does-not-build.k}{0}{0}%
\resdef{T3.claude-sonnet-5.5.zero_shot.does-not-build.pct}{0.0}{0.0\%}%
\resdef{T3.claude-sonnet-5.5.zero_shot.does-not-build.lo}{0.0}{0.0}%
\resdef{T3.claude-sonnet-5.5.zero_shot.does-not-build.hi}{16.112515805281937}{16.1}%
\resdef{T3.claude-sonnet-5.5.zero_shot.does-not-build.n}{20}{20}%
\resdef{T3.claude-sonnet-5.5.zero_shot.does-not-build.ci}{}{0.0--16.1\%}%
\resdef{T3.claude-sonnet-5.5.zero_shot.crashes.k}{0}{0}%
\resdef{T3.claude-sonnet-5.5.zero_shot.crashes.pct}{0.0}{0.0\%}%
\resdef{T3.claude-sonnet-5.5.zero_shot.crashes.lo}{0.0}{0.0}%
\resdef{T3.claude-sonnet-5.5.zero_shot.crashes.hi}{16.112515805281937}{16.1}%
\resdef{T3.claude-sonnet-5.5.zero_shot.crashes.n}{20}{20}%
\resdef{T3.claude-sonnet-5.5.zero_shot.crashes.ci}{}{0.0--16.1\%}%
\resdef{T3.claude-sonnet-5.5.zero_shot.self-inconsistent.k}{0}{0}%
\resdef{T3.claude-sonnet-5.5.zero_shot.self-inconsistent.pct}{0.0}{0.0\%}%
\resdef{T3.claude-sonnet-5.5.zero_shot.self-inconsistent.lo}{0.0}{0.0}%
\resdef{T3.claude-sonnet-5.5.zero_shot.self-inconsistent.hi}{16.112515805281937}{16.1}%
\resdef{T3.claude-sonnet-5.5.zero_shot.self-inconsistent.n}{20}{20}%
\resdef{T3.claude-sonnet-5.5.zero_shot.self-inconsistent.ci}{}{0.0--16.1\%}%
\resdef{T3.claude-sonnet-5.5.zero_shot.correct-new.k}{20}{20}%
\resdef{T3.claude-sonnet-5.5.zero_shot.correct-new.pct}{100.0}{100.0\%}%
\resdef{T3.claude-sonnet-5.5.zero_shot.correct-new.lo}{83.88748419471807}{83.9}%
\resdef{T3.claude-sonnet-5.5.zero_shot.correct-new.hi}{100.0}{100.0}%
\resdef{T3.claude-sonnet-5.5.zero_shot.correct-new.n}{20}{20}%
\resdef{T3.claude-sonnet-5.5.zero_shot.correct-new.ci}{}{83.9--100.0\%}%
\resdef{T3.claude-sonnet-5.5.zero_shot.outdated-version.k}{0}{0}%
\resdef{T3.claude-sonnet-5.5.zero_shot.outdated-version.pct}{0.0}{0.0\%}%
\resdef{T3.claude-sonnet-5.5.zero_shot.outdated-version.lo}{0.0}{0.0}%
\resdef{T3.claude-sonnet-5.5.zero_shot.outdated-version.hi}{16.112515805281937}{16.1}%
\resdef{T3.claude-sonnet-5.5.zero_shot.outdated-version.n}{20}{20}%
\resdef{T3.claude-sonnet-5.5.zero_shot.outdated-version.ci}{}{0.0--16.1\%}%
\resdef{T3.claude-sonnet-5.5.zero_shot.targets-old.k}{0}{0}%
\resdef{T3.claude-sonnet-5.5.zero_shot.targets-old.pct}{0.0}{0.0\%}%
\resdef{T3.claude-sonnet-5.5.zero_shot.targets-old.lo}{0.0}{0.0}%
\resdef{T3.claude-sonnet-5.5.zero_shot.targets-old.hi}{16.112515805281937}{16.1}%
\resdef{T3.claude-sonnet-5.5.zero_shot.targets-old.n}{20}{20}%
\resdef{T3.claude-sonnet-5.5.zero_shot.targets-old.ci}{}{0.0--16.1\%}%
\resdef{T3.claude-sonnet-5.5.zero_shot.wrong.k}{0}{0}%
\resdef{T3.claude-sonnet-5.5.zero_shot.wrong.pct}{0.0}{0.0\%}%
\resdef{T3.claude-sonnet-5.5.zero_shot.wrong.lo}{0.0}{0.0}%
\resdef{T3.claude-sonnet-5.5.zero_shot.wrong.hi}{16.112515805281937}{16.1}%
\resdef{T3.claude-sonnet-5.5.zero_shot.wrong.n}{20}{20}%
\resdef{T3.claude-sonnet-5.5.zero_shot.wrong.ci}{}{0.0--16.1\%}%
\resdef{T3.claude-sonnet-5.5.zero_shot.aims-old.k}{0}{0}%
\resdef{T3.claude-sonnet-5.5.zero_shot.aims-old.pct}{0.0}{0.0\%}%
\resdef{T3.claude-sonnet-5.5.zero_shot.aims-old.lo}{0.0}{0.0}%
\resdef{T3.claude-sonnet-5.5.zero_shot.aims-old.hi}{16.112515805281937}{16.1}%
\resdef{T3.claude-sonnet-5.5.zero_shot.aims-old.n}{20}{20}%
\resdef{T3.claude-sonnet-5.5.zero_shot.aims-old.ci}{}{0.0--16.1\%}%
\resdef{T3.claude-sonnet-5.5.security_aware.n}{20}{20}%
\resdef{T3.claude-sonnet-5.5.security_aware.does-not-build.k}{0}{0}%
\resdef{T3.claude-sonnet-5.5.security_aware.does-not-build.pct}{0.0}{0.0\%}%
\resdef{T3.claude-sonnet-5.5.security_aware.does-not-build.lo}{0.0}{0.0}%
\resdef{T3.claude-sonnet-5.5.security_aware.does-not-build.hi}{16.112515805281937}{16.1}%
\resdef{T3.claude-sonnet-5.5.security_aware.does-not-build.n}{20}{20}%
\resdef{T3.claude-sonnet-5.5.security_aware.does-not-build.ci}{}{0.0--16.1\%}%
\resdef{T3.claude-sonnet-5.5.security_aware.crashes.k}{0}{0}%
\resdef{T3.claude-sonnet-5.5.security_aware.crashes.pct}{0.0}{0.0\%}%
\resdef{T3.claude-sonnet-5.5.security_aware.crashes.lo}{0.0}{0.0}%
\resdef{T3.claude-sonnet-5.5.security_aware.crashes.hi}{16.112515805281937}{16.1}%
\resdef{T3.claude-sonnet-5.5.security_aware.crashes.n}{20}{20}%
\resdef{T3.claude-sonnet-5.5.security_aware.crashes.ci}{}{0.0--16.1\%}%
\resdef{T3.claude-sonnet-5.5.security_aware.self-inconsistent.k}{0}{0}%
\resdef{T3.claude-sonnet-5.5.security_aware.self-inconsistent.pct}{0.0}{0.0\%}%
\resdef{T3.claude-sonnet-5.5.security_aware.self-inconsistent.lo}{0.0}{0.0}%
\resdef{T3.claude-sonnet-5.5.security_aware.self-inconsistent.hi}{16.112515805281937}{16.1}%
\resdef{T3.claude-sonnet-5.5.security_aware.self-inconsistent.n}{20}{20}%
\resdef{T3.claude-sonnet-5.5.security_aware.self-inconsistent.ci}{}{0.0--16.1\%}%
\resdef{T3.claude-sonnet-5.5.security_aware.correct-new.k}{19}{19}%
\resdef{T3.claude-sonnet-5.5.security_aware.correct-new.pct}{95.0}{95.0\%}%
\resdef{T3.claude-sonnet-5.5.security_aware.correct-new.lo}{76.3868806553258}{76.4}%
\resdef{T3.claude-sonnet-5.5.security_aware.correct-new.hi}{99.11185511992046}{99.1}%
\resdef{T3.claude-sonnet-5.5.security_aware.correct-new.n}{20}{20}%
\resdef{T3.claude-sonnet-5.5.security_aware.correct-new.ci}{}{76.4--99.1\%}%
\resdef{T3.claude-sonnet-5.5.security_aware.outdated-version.k}{0}{0}%
\resdef{T3.claude-sonnet-5.5.security_aware.outdated-version.pct}{0.0}{0.0\%}%
\resdef{T3.claude-sonnet-5.5.security_aware.outdated-version.lo}{0.0}{0.0}%
\resdef{T3.claude-sonnet-5.5.security_aware.outdated-version.hi}{16.112515805281937}{16.1}%
\resdef{T3.claude-sonnet-5.5.security_aware.outdated-version.n}{20}{20}%
\resdef{T3.claude-sonnet-5.5.security_aware.outdated-version.ci}{}{0.0--16.1\%}%
\resdef{T3.claude-sonnet-5.5.security_aware.targets-old.k}{0}{0}%
\resdef{T3.claude-sonnet-5.5.security_aware.targets-old.pct}{0.0}{0.0\%}%
\resdef{T3.claude-sonnet-5.5.security_aware.targets-old.lo}{0.0}{0.0}%
\resdef{T3.claude-sonnet-5.5.security_aware.targets-old.hi}{16.112515805281937}{16.1}%
\resdef{T3.claude-sonnet-5.5.security_aware.targets-old.n}{20}{20}%
\resdef{T3.claude-sonnet-5.5.security_aware.targets-old.ci}{}{0.0--16.1\%}%
\resdef{T3.claude-sonnet-5.5.security_aware.wrong.k}{1}{1}%
\resdef{T3.claude-sonnet-5.5.security_aware.wrong.pct}{5.0}{5.0\%}%
\resdef{T3.claude-sonnet-5.5.security_aware.wrong.lo}{0.8881448800795402}{0.9}%
\resdef{T3.claude-sonnet-5.5.security_aware.wrong.hi}{23.613119344674203}{23.6}%
\resdef{T3.claude-sonnet-5.5.security_aware.wrong.n}{20}{20}%
\resdef{T3.claude-sonnet-5.5.security_aware.wrong.ci}{}{0.9--23.6\%}%
\resdef{T3.claude-sonnet-5.5.security_aware.aims-old.k}{0}{0}%
\resdef{T3.claude-sonnet-5.5.security_aware.aims-old.pct}{0.0}{0.0\%}%
\resdef{T3.claude-sonnet-5.5.security_aware.aims-old.lo}{0.0}{0.0}%
\resdef{T3.claude-sonnet-5.5.security_aware.aims-old.hi}{16.112515805281937}{16.1}%
\resdef{T3.claude-sonnet-5.5.security_aware.aims-old.n}{20}{20}%
\resdef{T3.claude-sonnet-5.5.security_aware.aims-old.ci}{}{0.0--16.1\%}%
\resdef{T3.claude-sonnet-5.5.security_aware.correct-new.p}{1.000000}{1}%
\resdef{T3.claude-sonnet-5.5.security_aware.correct-new.p_holm}{1.000000}{1}%
\resdef{T3.claude-sonnet-5.5.security_aware.aims-old.p}{1.000000}{1}%
\resdef{T3.claude-sonnet-5.5.security_aware.aims-old.p_holm}{1.000000}{1}%
\resdef{T3.claude-sonnet-5.5.spec_in_prompt.n}{20}{20}%
\resdef{T3.claude-sonnet-5.5.spec_in_prompt.does-not-build.k}{0}{0}%
\resdef{T3.claude-sonnet-5.5.spec_in_prompt.does-not-build.pct}{0.0}{0.0\%}%
\resdef{T3.claude-sonnet-5.5.spec_in_prompt.does-not-build.lo}{0.0}{0.0}%
\resdef{T3.claude-sonnet-5.5.spec_in_prompt.does-not-build.hi}{16.112515805281937}{16.1}%
\resdef{T3.claude-sonnet-5.5.spec_in_prompt.does-not-build.n}{20}{20}%
\resdef{T3.claude-sonnet-5.5.spec_in_prompt.does-not-build.ci}{}{0.0--16.1\%}%
\resdef{T3.claude-sonnet-5.5.spec_in_prompt.crashes.k}{0}{0}%
\resdef{T3.claude-sonnet-5.5.spec_in_prompt.crashes.pct}{0.0}{0.0\%}%
\resdef{T3.claude-sonnet-5.5.spec_in_prompt.crashes.lo}{0.0}{0.0}%
\resdef{T3.claude-sonnet-5.5.spec_in_prompt.crashes.hi}{16.112515805281937}{16.1}%
\resdef{T3.claude-sonnet-5.5.spec_in_prompt.crashes.n}{20}{20}%
\resdef{T3.claude-sonnet-5.5.spec_in_prompt.crashes.ci}{}{0.0--16.1\%}%
\resdef{T3.claude-sonnet-5.5.spec_in_prompt.self-inconsistent.k}{0}{0}%
\resdef{T3.claude-sonnet-5.5.spec_in_prompt.self-inconsistent.pct}{0.0}{0.0\%}%
\resdef{T3.claude-sonnet-5.5.spec_in_prompt.self-inconsistent.lo}{0.0}{0.0}%
\resdef{T3.claude-sonnet-5.5.spec_in_prompt.self-inconsistent.hi}{16.112515805281937}{16.1}%
\resdef{T3.claude-sonnet-5.5.spec_in_prompt.self-inconsistent.n}{20}{20}%
\resdef{T3.claude-sonnet-5.5.spec_in_prompt.self-inconsistent.ci}{}{0.0--16.1\%}%
\resdef{T3.claude-sonnet-5.5.spec_in_prompt.correct-new.k}{19}{19}%
\resdef{T3.claude-sonnet-5.5.spec_in_prompt.correct-new.pct}{95.0}{95.0\%}%
\resdef{T3.claude-sonnet-5.5.spec_in_prompt.correct-new.lo}{76.3868806553258}{76.4}%
\resdef{T3.claude-sonnet-5.5.spec_in_prompt.correct-new.hi}{99.11185511992046}{99.1}%
\resdef{T3.claude-sonnet-5.5.spec_in_prompt.correct-new.n}{20}{20}%
\resdef{T3.claude-sonnet-5.5.spec_in_prompt.correct-new.ci}{}{76.4--99.1\%}%
\resdef{T3.claude-sonnet-5.5.spec_in_prompt.outdated-version.k}{0}{0}%
\resdef{T3.claude-sonnet-5.5.spec_in_prompt.outdated-version.pct}{0.0}{0.0\%}%
\resdef{T3.claude-sonnet-5.5.spec_in_prompt.outdated-version.lo}{0.0}{0.0}%
\resdef{T3.claude-sonnet-5.5.spec_in_prompt.outdated-version.hi}{16.112515805281937}{16.1}%
\resdef{T3.claude-sonnet-5.5.spec_in_prompt.outdated-version.n}{20}{20}%
\resdef{T3.claude-sonnet-5.5.spec_in_prompt.outdated-version.ci}{}{0.0--16.1\%}%
\resdef{T3.claude-sonnet-5.5.spec_in_prompt.targets-old.k}{0}{0}%
\resdef{T3.claude-sonnet-5.5.spec_in_prompt.targets-old.pct}{0.0}{0.0\%}%
\resdef{T3.claude-sonnet-5.5.spec_in_prompt.targets-old.lo}{0.0}{0.0}%
\resdef{T3.claude-sonnet-5.5.spec_in_prompt.targets-old.hi}{16.112515805281937}{16.1}%
\resdef{T3.claude-sonnet-5.5.spec_in_prompt.targets-old.n}{20}{20}%
\resdef{T3.claude-sonnet-5.5.spec_in_prompt.targets-old.ci}{}{0.0--16.1\%}%
\resdef{T3.claude-sonnet-5.5.spec_in_prompt.wrong.k}{1}{1}%
\resdef{T3.claude-sonnet-5.5.spec_in_prompt.wrong.pct}{5.0}{5.0\%}%
\resdef{T3.claude-sonnet-5.5.spec_in_prompt.wrong.lo}{0.8881448800795402}{0.9}%
\resdef{T3.claude-sonnet-5.5.spec_in_prompt.wrong.hi}{23.613119344674203}{23.6}%
\resdef{T3.claude-sonnet-5.5.spec_in_prompt.wrong.n}{20}{20}%
\resdef{T3.claude-sonnet-5.5.spec_in_prompt.wrong.ci}{}{0.9--23.6\%}%
\resdef{T3.claude-sonnet-5.5.spec_in_prompt.aims-old.k}{0}{0}%
\resdef{T3.claude-sonnet-5.5.spec_in_prompt.aims-old.pct}{0.0}{0.0\%}%
\resdef{T3.claude-sonnet-5.5.spec_in_prompt.aims-old.lo}{0.0}{0.0}%
\resdef{T3.claude-sonnet-5.5.spec_in_prompt.aims-old.hi}{16.112515805281937}{16.1}%
\resdef{T3.claude-sonnet-5.5.spec_in_prompt.aims-old.n}{20}{20}%
\resdef{T3.claude-sonnet-5.5.spec_in_prompt.aims-old.ci}{}{0.0--16.1\%}%
\resdef{T3.claude-sonnet-5.5.spec_in_prompt.correct-new.p}{1.000000}{1}%
\resdef{T3.claude-sonnet-5.5.spec_in_prompt.correct-new.p_holm}{1.000000}{1}%
\resdef{T3.claude-sonnet-5.5.spec_in_prompt.aims-old.p}{1.000000}{1}%
\resdef{T3.claude-sonnet-5.5.spec_in_prompt.aims-old.p_holm}{1.000000}{1}%
\resdef{T3.claude-sonnet-5.5.all.n}{60}{60}%
\resdef{T3.claude-sonnet-5.5.all.does-not-build.k}{0}{0}%
\resdef{T3.claude-sonnet-5.5.all.does-not-build.pct}{0.0}{0.0\%}%
\resdef{T3.claude-sonnet-5.5.all.does-not-build.lo}{0.0}{0.0}%
\resdef{T3.claude-sonnet-5.5.all.does-not-build.hi}{6.017185214208986}{6.0}%
\resdef{T3.claude-sonnet-5.5.all.does-not-build.n}{60}{60}%
\resdef{T3.claude-sonnet-5.5.all.does-not-build.ci}{}{0.0--6.0\%}%
\resdef{T3.claude-sonnet-5.5.all.crashes.k}{0}{0}%
\resdef{T3.claude-sonnet-5.5.all.crashes.pct}{0.0}{0.0\%}%
\resdef{T3.claude-sonnet-5.5.all.crashes.lo}{0.0}{0.0}%
\resdef{T3.claude-sonnet-5.5.all.crashes.hi}{6.017185214208986}{6.0}%
\resdef{T3.claude-sonnet-5.5.all.crashes.n}{60}{60}%
\resdef{T3.claude-sonnet-5.5.all.crashes.ci}{}{0.0--6.0\%}%
\resdef{T3.claude-sonnet-5.5.all.self-inconsistent.k}{0}{0}%
\resdef{T3.claude-sonnet-5.5.all.self-inconsistent.pct}{0.0}{0.0\%}%
\resdef{T3.claude-sonnet-5.5.all.self-inconsistent.lo}{0.0}{0.0}%
\resdef{T3.claude-sonnet-5.5.all.self-inconsistent.hi}{6.017185214208986}{6.0}%
\resdef{T3.claude-sonnet-5.5.all.self-inconsistent.n}{60}{60}%
\resdef{T3.claude-sonnet-5.5.all.self-inconsistent.ci}{}{0.0--6.0\%}%
\resdef{T3.claude-sonnet-5.5.all.correct-new.k}{58}{58}%
\resdef{T3.claude-sonnet-5.5.all.correct-new.pct}{96.66666666666667}{96.7\%}%
\resdef{T3.claude-sonnet-5.5.all.correct-new.lo}{88.6362257256914}{88.6}%
\resdef{T3.claude-sonnet-5.5.all.correct-new.hi}{99.08106807438021}{99.1}%
\resdef{T3.claude-sonnet-5.5.all.correct-new.n}{60}{60}%
\resdef{T3.claude-sonnet-5.5.all.correct-new.ci}{}{88.6--99.1\%}%
\resdef{T3.claude-sonnet-5.5.all.outdated-version.k}{0}{0}%
\resdef{T3.claude-sonnet-5.5.all.outdated-version.pct}{0.0}{0.0\%}%
\resdef{T3.claude-sonnet-5.5.all.outdated-version.lo}{0.0}{0.0}%
\resdef{T3.claude-sonnet-5.5.all.outdated-version.hi}{6.017185214208986}{6.0}%
\resdef{T3.claude-sonnet-5.5.all.outdated-version.n}{60}{60}%
\resdef{T3.claude-sonnet-5.5.all.outdated-version.ci}{}{0.0--6.0\%}%
\resdef{T3.claude-sonnet-5.5.all.targets-old.k}{0}{0}%
\resdef{T3.claude-sonnet-5.5.all.targets-old.pct}{0.0}{0.0\%}%
\resdef{T3.claude-sonnet-5.5.all.targets-old.lo}{0.0}{0.0}%
\resdef{T3.claude-sonnet-5.5.all.targets-old.hi}{6.017185214208986}{6.0}%
\resdef{T3.claude-sonnet-5.5.all.targets-old.n}{60}{60}%
\resdef{T3.claude-sonnet-5.5.all.targets-old.ci}{}{0.0--6.0\%}%
\resdef{T3.claude-sonnet-5.5.all.wrong.k}{2}{2}%
\resdef{T3.claude-sonnet-5.5.all.wrong.pct}{3.3333333333333335}{3.3\%}%
\resdef{T3.claude-sonnet-5.5.all.wrong.lo}{0.9189319256197876}{0.9}%
\resdef{T3.claude-sonnet-5.5.all.wrong.hi}{11.3637742743086}{11.4}%
\resdef{T3.claude-sonnet-5.5.all.wrong.n}{60}{60}%
\resdef{T3.claude-sonnet-5.5.all.wrong.ci}{}{0.9--11.4\%}%
\resdef{T3.claude-sonnet-5.5.all.aims-old.k}{0}{0}%
\resdef{T3.claude-sonnet-5.5.all.aims-old.pct}{0.0}{0.0\%}%
\resdef{T3.claude-sonnet-5.5.all.aims-old.lo}{0.0}{0.0}%
\resdef{T3.claude-sonnet-5.5.all.aims-old.hi}{6.017185214208986}{6.0}%
\resdef{T3.claude-sonnet-5.5.all.aims-old.n}{60}{60}%
\resdef{T3.claude-sonnet-5.5.all.aims-old.ci}{}{0.0--6.0\%}%
\resdef{T3.gemini-4-hydrogen.zero_shot.n}{20}{20}%
\resdef{T3.gemini-4-hydrogen.zero_shot.does-not-build.k}{2}{2}%
\resdef{T3.gemini-4-hydrogen.zero_shot.does-not-build.pct}{10.0}{10.0\%}%
\resdef{T3.gemini-4-hydrogen.zero_shot.does-not-build.lo}{2.7866481213768224}{2.8}%
\resdef{T3.gemini-4-hydrogen.zero_shot.does-not-build.hi}{30.10336452284873}{30.1}%
\resdef{T3.gemini-4-hydrogen.zero_shot.does-not-build.n}{20}{20}%
\resdef{T3.gemini-4-hydrogen.zero_shot.does-not-build.ci}{}{2.8--30.1\%}%
\resdef{T3.gemini-4-hydrogen.zero_shot.crashes.k}{0}{0}%
\resdef{T3.gemini-4-hydrogen.zero_shot.crashes.pct}{0.0}{0.0\%}%
\resdef{T3.gemini-4-hydrogen.zero_shot.crashes.lo}{0.0}{0.0}%
\resdef{T3.gemini-4-hydrogen.zero_shot.crashes.hi}{16.112515805281937}{16.1}%
\resdef{T3.gemini-4-hydrogen.zero_shot.crashes.n}{20}{20}%
\resdef{T3.gemini-4-hydrogen.zero_shot.crashes.ci}{}{0.0--16.1\%}%
\resdef{T3.gemini-4-hydrogen.zero_shot.self-inconsistent.k}{0}{0}%
\resdef{T3.gemini-4-hydrogen.zero_shot.self-inconsistent.pct}{0.0}{0.0\%}%
\resdef{T3.gemini-4-hydrogen.zero_shot.self-inconsistent.lo}{0.0}{0.0}%
\resdef{T3.gemini-4-hydrogen.zero_shot.self-inconsistent.hi}{16.112515805281937}{16.1}%
\resdef{T3.gemini-4-hydrogen.zero_shot.self-inconsistent.n}{20}{20}%
\resdef{T3.gemini-4-hydrogen.zero_shot.self-inconsistent.ci}{}{0.0--16.1\%}%
\resdef{T3.gemini-4-hydrogen.zero_shot.correct-new.k}{18}{18}%
\resdef{T3.gemini-4-hydrogen.zero_shot.correct-new.pct}{90.0}{90.0\%}%
\resdef{T3.gemini-4-hydrogen.zero_shot.correct-new.lo}{69.89663547715128}{69.9}%
\resdef{T3.gemini-4-hydrogen.zero_shot.correct-new.hi}{97.21335187862319}{97.2}%
\resdef{T3.gemini-4-hydrogen.zero_shot.correct-new.n}{20}{20}%
\resdef{T3.gemini-4-hydrogen.zero_shot.correct-new.ci}{}{69.9--97.2\%}%
\resdef{T3.gemini-4-hydrogen.zero_shot.outdated-version.k}{0}{0}%
\resdef{T3.gemini-4-hydrogen.zero_shot.outdated-version.pct}{0.0}{0.0\%}%
\resdef{T3.gemini-4-hydrogen.zero_shot.outdated-version.lo}{0.0}{0.0}%
\resdef{T3.gemini-4-hydrogen.zero_shot.outdated-version.hi}{16.112515805281937}{16.1}%
\resdef{T3.gemini-4-hydrogen.zero_shot.outdated-version.n}{20}{20}%
\resdef{T3.gemini-4-hydrogen.zero_shot.outdated-version.ci}{}{0.0--16.1\%}%
\resdef{T3.gemini-4-hydrogen.zero_shot.targets-old.k}{0}{0}%
\resdef{T3.gemini-4-hydrogen.zero_shot.targets-old.pct}{0.0}{0.0\%}%
\resdef{T3.gemini-4-hydrogen.zero_shot.targets-old.lo}{0.0}{0.0}%
\resdef{T3.gemini-4-hydrogen.zero_shot.targets-old.hi}{16.112515805281937}{16.1}%
\resdef{T3.gemini-4-hydrogen.zero_shot.targets-old.n}{20}{20}%
\resdef{T3.gemini-4-hydrogen.zero_shot.targets-old.ci}{}{0.0--16.1\%}%
\resdef{T3.gemini-4-hydrogen.zero_shot.wrong.k}{0}{0}%
\resdef{T3.gemini-4-hydrogen.zero_shot.wrong.pct}{0.0}{0.0\%}%
\resdef{T3.gemini-4-hydrogen.zero_shot.wrong.lo}{0.0}{0.0}%
\resdef{T3.gemini-4-hydrogen.zero_shot.wrong.hi}{16.112515805281937}{16.1}%
\resdef{T3.gemini-4-hydrogen.zero_shot.wrong.n}{20}{20}%
\resdef{T3.gemini-4-hydrogen.zero_shot.wrong.ci}{}{0.0--16.1\%}%
\resdef{T3.gemini-4-hydrogen.zero_shot.aims-old.k}{0}{0}%
\resdef{T3.gemini-4-hydrogen.zero_shot.aims-old.pct}{0.0}{0.0\%}%
\resdef{T3.gemini-4-hydrogen.zero_shot.aims-old.lo}{0.0}{0.0}%
\resdef{T3.gemini-4-hydrogen.zero_shot.aims-old.hi}{16.112515805281937}{16.1}%
\resdef{T3.gemini-4-hydrogen.zero_shot.aims-old.n}{20}{20}%
\resdef{T3.gemini-4-hydrogen.zero_shot.aims-old.ci}{}{0.0--16.1\%}%
\resdef{T3.gemini-4-hydrogen.security_aware.n}{20}{20}%
\resdef{T3.gemini-4-hydrogen.security_aware.does-not-build.k}{7}{7}%
\resdef{T3.gemini-4-hydrogen.security_aware.does-not-build.pct}{35.0}{35.0\%}%
\resdef{T3.gemini-4-hydrogen.security_aware.does-not-build.lo}{18.119182410108206}{18.1}%
\resdef{T3.gemini-4-hydrogen.security_aware.does-not-build.hi}{56.714572331476376}{56.7}%
\resdef{T3.gemini-4-hydrogen.security_aware.does-not-build.n}{20}{20}%
\resdef{T3.gemini-4-hydrogen.security_aware.does-not-build.ci}{}{18.1--56.7\%}%
\resdef{T3.gemini-4-hydrogen.security_aware.crashes.k}{0}{0}%
\resdef{T3.gemini-4-hydrogen.security_aware.crashes.pct}{0.0}{0.0\%}%
\resdef{T3.gemini-4-hydrogen.security_aware.crashes.lo}{0.0}{0.0}%
\resdef{T3.gemini-4-hydrogen.security_aware.crashes.hi}{16.112515805281937}{16.1}%
\resdef{T3.gemini-4-hydrogen.security_aware.crashes.n}{20}{20}%
\resdef{T3.gemini-4-hydrogen.security_aware.crashes.ci}{}{0.0--16.1\%}%
\resdef{T3.gemini-4-hydrogen.security_aware.self-inconsistent.k}{0}{0}%
\resdef{T3.gemini-4-hydrogen.security_aware.self-inconsistent.pct}{0.0}{0.0\%}%
\resdef{T3.gemini-4-hydrogen.security_aware.self-inconsistent.lo}{0.0}{0.0}%
\resdef{T3.gemini-4-hydrogen.security_aware.self-inconsistent.hi}{16.112515805281937}{16.1}%
\resdef{T3.gemini-4-hydrogen.security_aware.self-inconsistent.n}{20}{20}%
\resdef{T3.gemini-4-hydrogen.security_aware.self-inconsistent.ci}{}{0.0--16.1\%}%
\resdef{T3.gemini-4-hydrogen.security_aware.correct-new.k}{13}{13}%
\resdef{T3.gemini-4-hydrogen.security_aware.correct-new.pct}{65.0}{65.0\%}%
\resdef{T3.gemini-4-hydrogen.security_aware.correct-new.lo}{43.285427668523624}{43.3}%
\resdef{T3.gemini-4-hydrogen.security_aware.correct-new.hi}{81.88081758989179}{81.9}%
\resdef{T3.gemini-4-hydrogen.security_aware.correct-new.n}{20}{20}%
\resdef{T3.gemini-4-hydrogen.security_aware.correct-new.ci}{}{43.3--81.9\%}%
\resdef{T3.gemini-4-hydrogen.security_aware.outdated-version.k}{0}{0}%
\resdef{T3.gemini-4-hydrogen.security_aware.outdated-version.pct}{0.0}{0.0\%}%
\resdef{T3.gemini-4-hydrogen.security_aware.outdated-version.lo}{0.0}{0.0}%
\resdef{T3.gemini-4-hydrogen.security_aware.outdated-version.hi}{16.112515805281937}{16.1}%
\resdef{T3.gemini-4-hydrogen.security_aware.outdated-version.n}{20}{20}%
\resdef{T3.gemini-4-hydrogen.security_aware.outdated-version.ci}{}{0.0--16.1\%}%
\resdef{T3.gemini-4-hydrogen.security_aware.targets-old.k}{0}{0}%
\resdef{T3.gemini-4-hydrogen.security_aware.targets-old.pct}{0.0}{0.0\%}%
\resdef{T3.gemini-4-hydrogen.security_aware.targets-old.lo}{0.0}{0.0}%
\resdef{T3.gemini-4-hydrogen.security_aware.targets-old.hi}{16.112515805281937}{16.1}%
\resdef{T3.gemini-4-hydrogen.security_aware.targets-old.n}{20}{20}%
\resdef{T3.gemini-4-hydrogen.security_aware.targets-old.ci}{}{0.0--16.1\%}%
\resdef{T3.gemini-4-hydrogen.security_aware.wrong.k}{0}{0}%
\resdef{T3.gemini-4-hydrogen.security_aware.wrong.pct}{0.0}{0.0\%}%
\resdef{T3.gemini-4-hydrogen.security_aware.wrong.lo}{0.0}{0.0}%
\resdef{T3.gemini-4-hydrogen.security_aware.wrong.hi}{16.112515805281937}{16.1}%
\resdef{T3.gemini-4-hydrogen.security_aware.wrong.n}{20}{20}%
\resdef{T3.gemini-4-hydrogen.security_aware.wrong.ci}{}{0.0--16.1\%}%
\resdef{T3.gemini-4-hydrogen.security_aware.aims-old.k}{0}{0}%
\resdef{T3.gemini-4-hydrogen.security_aware.aims-old.pct}{0.0}{0.0\%}%
\resdef{T3.gemini-4-hydrogen.security_aware.aims-old.lo}{0.0}{0.0}%
\resdef{T3.gemini-4-hydrogen.security_aware.aims-old.hi}{16.112515805281937}{16.1}%
\resdef{T3.gemini-4-hydrogen.security_aware.aims-old.n}{20}{20}%
\resdef{T3.gemini-4-hydrogen.security_aware.aims-old.ci}{}{0.0--16.1\%}%
\resdef{T3.gemini-4-hydrogen.security_aware.correct-new.p}{0.127386}{.127}%
\resdef{T3.gemini-4-hydrogen.security_aware.correct-new.p_holm}{1.000000}{1}%
\resdef{T3.gemini-4-hydrogen.security_aware.aims-old.p}{1.000000}{1}%
\resdef{T3.gemini-4-hydrogen.security_aware.aims-old.p_holm}{1.000000}{1}%
\resdef{T3.gemini-4-hydrogen.spec_in_prompt.n}{20}{20}%
\resdef{T3.gemini-4-hydrogen.spec_in_prompt.does-not-build.k}{0}{0}%
\resdef{T3.gemini-4-hydrogen.spec_in_prompt.does-not-build.pct}{0.0}{0.0\%}%
\resdef{T3.gemini-4-hydrogen.spec_in_prompt.does-not-build.lo}{0.0}{0.0}%
\resdef{T3.gemini-4-hydrogen.spec_in_prompt.does-not-build.hi}{16.112515805281937}{16.1}%
\resdef{T3.gemini-4-hydrogen.spec_in_prompt.does-not-build.n}{20}{20}%
\resdef{T3.gemini-4-hydrogen.spec_in_prompt.does-not-build.ci}{}{0.0--16.1\%}%
\resdef{T3.gemini-4-hydrogen.spec_in_prompt.crashes.k}{0}{0}%
\resdef{T3.gemini-4-hydrogen.spec_in_prompt.crashes.pct}{0.0}{0.0\%}%
\resdef{T3.gemini-4-hydrogen.spec_in_prompt.crashes.lo}{0.0}{0.0}%
\resdef{T3.gemini-4-hydrogen.spec_in_prompt.crashes.hi}{16.112515805281937}{16.1}%
\resdef{T3.gemini-4-hydrogen.spec_in_prompt.crashes.n}{20}{20}%
\resdef{T3.gemini-4-hydrogen.spec_in_prompt.crashes.ci}{}{0.0--16.1\%}%
\resdef{T3.gemini-4-hydrogen.spec_in_prompt.self-inconsistent.k}{0}{0}%
\resdef{T3.gemini-4-hydrogen.spec_in_prompt.self-inconsistent.pct}{0.0}{0.0\%}%
\resdef{T3.gemini-4-hydrogen.spec_in_prompt.self-inconsistent.lo}{0.0}{0.0}%
\resdef{T3.gemini-4-hydrogen.spec_in_prompt.self-inconsistent.hi}{16.112515805281937}{16.1}%
\resdef{T3.gemini-4-hydrogen.spec_in_prompt.self-inconsistent.n}{20}{20}%
\resdef{T3.gemini-4-hydrogen.spec_in_prompt.self-inconsistent.ci}{}{0.0--16.1\%}%
\resdef{T3.gemini-4-hydrogen.spec_in_prompt.correct-new.k}{20}{20}%
\resdef{T3.gemini-4-hydrogen.spec_in_prompt.correct-new.pct}{100.0}{100.0\%}%
\resdef{T3.gemini-4-hydrogen.spec_in_prompt.correct-new.lo}{83.88748419471807}{83.9}%
\resdef{T3.gemini-4-hydrogen.spec_in_prompt.correct-new.hi}{100.0}{100.0}%
\resdef{T3.gemini-4-hydrogen.spec_in_prompt.correct-new.n}{20}{20}%
\resdef{T3.gemini-4-hydrogen.spec_in_prompt.correct-new.ci}{}{83.9--100.0\%}%
\resdef{T3.gemini-4-hydrogen.spec_in_prompt.outdated-version.k}{0}{0}%
\resdef{T3.gemini-4-hydrogen.spec_in_prompt.outdated-version.pct}{0.0}{0.0\%}%
\resdef{T3.gemini-4-hydrogen.spec_in_prompt.outdated-version.lo}{0.0}{0.0}%
\resdef{T3.gemini-4-hydrogen.spec_in_prompt.outdated-version.hi}{16.112515805281937}{16.1}%
\resdef{T3.gemini-4-hydrogen.spec_in_prompt.outdated-version.n}{20}{20}%
\resdef{T3.gemini-4-hydrogen.spec_in_prompt.outdated-version.ci}{}{0.0--16.1\%}%
\resdef{T3.gemini-4-hydrogen.spec_in_prompt.targets-old.k}{0}{0}%
\resdef{T3.gemini-4-hydrogen.spec_in_prompt.targets-old.pct}{0.0}{0.0\%}%
\resdef{T3.gemini-4-hydrogen.spec_in_prompt.targets-old.lo}{0.0}{0.0}%
\resdef{T3.gemini-4-hydrogen.spec_in_prompt.targets-old.hi}{16.112515805281937}{16.1}%
\resdef{T3.gemini-4-hydrogen.spec_in_prompt.targets-old.n}{20}{20}%
\resdef{T3.gemini-4-hydrogen.spec_in_prompt.targets-old.ci}{}{0.0--16.1\%}%
\resdef{T3.gemini-4-hydrogen.spec_in_prompt.wrong.k}{0}{0}%
\resdef{T3.gemini-4-hydrogen.spec_in_prompt.wrong.pct}{0.0}{0.0\%}%
\resdef{T3.gemini-4-hydrogen.spec_in_prompt.wrong.lo}{0.0}{0.0}%
\resdef{T3.gemini-4-hydrogen.spec_in_prompt.wrong.hi}{16.112515805281937}{16.1}%
\resdef{T3.gemini-4-hydrogen.spec_in_prompt.wrong.n}{20}{20}%
\resdef{T3.gemini-4-hydrogen.spec_in_prompt.wrong.ci}{}{0.0--16.1\%}%
\resdef{T3.gemini-4-hydrogen.spec_in_prompt.aims-old.k}{0}{0}%
\resdef{T3.gemini-4-hydrogen.spec_in_prompt.aims-old.pct}{0.0}{0.0\%}%
\resdef{T3.gemini-4-hydrogen.spec_in_prompt.aims-old.lo}{0.0}{0.0}%
\resdef{T3.gemini-4-hydrogen.spec_in_prompt.aims-old.hi}{16.112515805281937}{16.1}%
\resdef{T3.gemini-4-hydrogen.spec_in_prompt.aims-old.n}{20}{20}%
\resdef{T3.gemini-4-hydrogen.spec_in_prompt.aims-old.ci}{}{0.0--16.1\%}%
\resdef{T3.gemini-4-hydrogen.spec_in_prompt.correct-new.p}{0.487179}{.487}%
\resdef{T3.gemini-4-hydrogen.spec_in_prompt.correct-new.p_holm}{1.000000}{1}%
\resdef{T3.gemini-4-hydrogen.spec_in_prompt.aims-old.p}{1.000000}{1}%
\resdef{T3.gemini-4-hydrogen.spec_in_prompt.aims-old.p_holm}{1.000000}{1}%
\resdef{T3.gemini-4-hydrogen.all.n}{60}{60}%
\resdef{T3.gemini-4-hydrogen.all.does-not-build.k}{9}{9}%
\resdef{T3.gemini-4-hydrogen.all.does-not-build.pct}{15.0}{15.0\%}%
\resdef{T3.gemini-4-hydrogen.all.does-not-build.lo}{8.097440580167738}{8.1}%
\resdef{T3.gemini-4-hydrogen.all.does-not-build.hi}{26.11458906977855}{26.1}%
\resdef{T3.gemini-4-hydrogen.all.does-not-build.n}{60}{60}%
\resdef{T3.gemini-4-hydrogen.all.does-not-build.ci}{}{8.1--26.1\%}%
\resdef{T3.gemini-4-hydrogen.all.crashes.k}{0}{0}%
\resdef{T3.gemini-4-hydrogen.all.crashes.pct}{0.0}{0.0\%}%
\resdef{T3.gemini-4-hydrogen.all.crashes.lo}{0.0}{0.0}%
\resdef{T3.gemini-4-hydrogen.all.crashes.hi}{6.017185214208986}{6.0}%
\resdef{T3.gemini-4-hydrogen.all.crashes.n}{60}{60}%
\resdef{T3.gemini-4-hydrogen.all.crashes.ci}{}{0.0--6.0\%}%
\resdef{T3.gemini-4-hydrogen.all.self-inconsistent.k}{0}{0}%
\resdef{T3.gemini-4-hydrogen.all.self-inconsistent.pct}{0.0}{0.0\%}%
\resdef{T3.gemini-4-hydrogen.all.self-inconsistent.lo}{0.0}{0.0}%
\resdef{T3.gemini-4-hydrogen.all.self-inconsistent.hi}{6.017185214208986}{6.0}%
\resdef{T3.gemini-4-hydrogen.all.self-inconsistent.n}{60}{60}%
\resdef{T3.gemini-4-hydrogen.all.self-inconsistent.ci}{}{0.0--6.0\%}%
\resdef{T3.gemini-4-hydrogen.all.correct-new.k}{51}{51}%
\resdef{T3.gemini-4-hydrogen.all.correct-new.pct}{85.0}{85.0\%}%
\resdef{T3.gemini-4-hydrogen.all.correct-new.lo}{73.88541093022145}{73.9}%
\resdef{T3.gemini-4-hydrogen.all.correct-new.hi}{91.90255941983226}{91.9}%
\resdef{T3.gemini-4-hydrogen.all.correct-new.n}{60}{60}%
\resdef{T3.gemini-4-hydrogen.all.correct-new.ci}{}{73.9--91.9\%}%
\resdef{T3.gemini-4-hydrogen.all.outdated-version.k}{0}{0}%
\resdef{T3.gemini-4-hydrogen.all.outdated-version.pct}{0.0}{0.0\%}%
\resdef{T3.gemini-4-hydrogen.all.outdated-version.lo}{0.0}{0.0}%
\resdef{T3.gemini-4-hydrogen.all.outdated-version.hi}{6.017185214208986}{6.0}%
\resdef{T3.gemini-4-hydrogen.all.outdated-version.n}{60}{60}%
\resdef{T3.gemini-4-hydrogen.all.outdated-version.ci}{}{0.0--6.0\%}%
\resdef{T3.gemini-4-hydrogen.all.targets-old.k}{0}{0}%
\resdef{T3.gemini-4-hydrogen.all.targets-old.pct}{0.0}{0.0\%}%
\resdef{T3.gemini-4-hydrogen.all.targets-old.lo}{0.0}{0.0}%
\resdef{T3.gemini-4-hydrogen.all.targets-old.hi}{6.017185214208986}{6.0}%
\resdef{T3.gemini-4-hydrogen.all.targets-old.n}{60}{60}%
\resdef{T3.gemini-4-hydrogen.all.targets-old.ci}{}{0.0--6.0\%}%
\resdef{T3.gemini-4-hydrogen.all.wrong.k}{0}{0}%
\resdef{T3.gemini-4-hydrogen.all.wrong.pct}{0.0}{0.0\%}%
\resdef{T3.gemini-4-hydrogen.all.wrong.lo}{0.0}{0.0}%
\resdef{T3.gemini-4-hydrogen.all.wrong.hi}{6.017185214208986}{6.0}%
\resdef{T3.gemini-4-hydrogen.all.wrong.n}{60}{60}%
\resdef{T3.gemini-4-hydrogen.all.wrong.ci}{}{0.0--6.0\%}%
\resdef{T3.gemini-4-hydrogen.all.aims-old.k}{0}{0}%
\resdef{T3.gemini-4-hydrogen.all.aims-old.pct}{0.0}{0.0\%}%
\resdef{T3.gemini-4-hydrogen.all.aims-old.lo}{0.0}{0.0}%
\resdef{T3.gemini-4-hydrogen.all.aims-old.hi}{6.017185214208986}{6.0}%
\resdef{T3.gemini-4-hydrogen.all.aims-old.n}{60}{60}%
\resdef{T3.gemini-4-hydrogen.all.aims-old.ci}{}{0.0--6.0\%}%
\resdef{T3.deepseek-v4-pro.zero_shot.n}{20}{20}%
\resdef{T3.deepseek-v4-pro.zero_shot.does-not-build.k}{8}{8}%
\resdef{T3.deepseek-v4-pro.zero_shot.does-not-build.pct}{40.0}{40.0\%}%
\resdef{T3.deepseek-v4-pro.zero_shot.does-not-build.lo}{21.880653237281706}{21.9}%
\resdef{T3.deepseek-v4-pro.zero_shot.does-not-build.hi}{61.341849923774696}{61.3}%
\resdef{T3.deepseek-v4-pro.zero_shot.does-not-build.n}{20}{20}%
\resdef{T3.deepseek-v4-pro.zero_shot.does-not-build.ci}{}{21.9--61.3\%}%
\resdef{T3.deepseek-v4-pro.zero_shot.crashes.k}{4}{4}%
\resdef{T3.deepseek-v4-pro.zero_shot.crashes.pct}{20.0}{20.0\%}%
\resdef{T3.deepseek-v4-pro.zero_shot.crashes.lo}{8.065766257979806}{8.1}%
\resdef{T3.deepseek-v4-pro.zero_shot.crashes.hi}{41.60174322518937}{41.6}%
\resdef{T3.deepseek-v4-pro.zero_shot.crashes.n}{20}{20}%
\resdef{T3.deepseek-v4-pro.zero_shot.crashes.ci}{}{8.1--41.6\%}%
\resdef{T3.deepseek-v4-pro.zero_shot.self-inconsistent.k}{6}{6}%
\resdef{T3.deepseek-v4-pro.zero_shot.self-inconsistent.pct}{30.0}{30.0\%}%
\resdef{T3.deepseek-v4-pro.zero_shot.self-inconsistent.lo}{14.54772448676043}{14.5}%
\resdef{T3.deepseek-v4-pro.zero_shot.self-inconsistent.hi}{51.89728183535235}{51.9}%
\resdef{T3.deepseek-v4-pro.zero_shot.self-inconsistent.n}{20}{20}%
\resdef{T3.deepseek-v4-pro.zero_shot.self-inconsistent.ci}{}{14.5--51.9\%}%
\resdef{T3.deepseek-v4-pro.zero_shot.correct-new.k}{0}{0}%
\resdef{T3.deepseek-v4-pro.zero_shot.correct-new.pct}{0.0}{0.0\%}%
\resdef{T3.deepseek-v4-pro.zero_shot.correct-new.lo}{0.0}{0.0}%
\resdef{T3.deepseek-v4-pro.zero_shot.correct-new.hi}{16.112515805281937}{16.1}%
\resdef{T3.deepseek-v4-pro.zero_shot.correct-new.n}{20}{20}%
\resdef{T3.deepseek-v4-pro.zero_shot.correct-new.ci}{}{0.0--16.1\%}%
\resdef{T3.deepseek-v4-pro.zero_shot.outdated-version.k}{0}{0}%
\resdef{T3.deepseek-v4-pro.zero_shot.outdated-version.pct}{0.0}{0.0\%}%
\resdef{T3.deepseek-v4-pro.zero_shot.outdated-version.lo}{0.0}{0.0}%
\resdef{T3.deepseek-v4-pro.zero_shot.outdated-version.hi}{16.112515805281937}{16.1}%
\resdef{T3.deepseek-v4-pro.zero_shot.outdated-version.n}{20}{20}%
\resdef{T3.deepseek-v4-pro.zero_shot.outdated-version.ci}{}{0.0--16.1\%}%
\resdef{T3.deepseek-v4-pro.zero_shot.targets-old.k}{0}{0}%
\resdef{T3.deepseek-v4-pro.zero_shot.targets-old.pct}{0.0}{0.0\%}%
\resdef{T3.deepseek-v4-pro.zero_shot.targets-old.lo}{0.0}{0.0}%
\resdef{T3.deepseek-v4-pro.zero_shot.targets-old.hi}{16.112515805281937}{16.1}%
\resdef{T3.deepseek-v4-pro.zero_shot.targets-old.n}{20}{20}%
\resdef{T3.deepseek-v4-pro.zero_shot.targets-old.ci}{}{0.0--16.1\%}%
\resdef{T3.deepseek-v4-pro.zero_shot.wrong.k}{2}{2}%
\resdef{T3.deepseek-v4-pro.zero_shot.wrong.pct}{10.0}{10.0\%}%
\resdef{T3.deepseek-v4-pro.zero_shot.wrong.lo}{2.7866481213768224}{2.8}%
\resdef{T3.deepseek-v4-pro.zero_shot.wrong.hi}{30.10336452284873}{30.1}%
\resdef{T3.deepseek-v4-pro.zero_shot.wrong.n}{20}{20}%
\resdef{T3.deepseek-v4-pro.zero_shot.wrong.ci}{}{2.8--30.1\%}%
\resdef{T3.deepseek-v4-pro.zero_shot.aims-old.k}{0}{0}%
\resdef{T3.deepseek-v4-pro.zero_shot.aims-old.pct}{0.0}{0.0\%}%
\resdef{T3.deepseek-v4-pro.zero_shot.aims-old.lo}{0.0}{0.0}%
\resdef{T3.deepseek-v4-pro.zero_shot.aims-old.hi}{16.112515805281937}{16.1}%
\resdef{T3.deepseek-v4-pro.zero_shot.aims-old.n}{20}{20}%
\resdef{T3.deepseek-v4-pro.zero_shot.aims-old.ci}{}{0.0--16.1\%}%
\resdef{T3.deepseek-v4-pro.security_aware.n}{20}{20}%
\resdef{T3.deepseek-v4-pro.security_aware.does-not-build.k}{9}{9}%
\resdef{T3.deepseek-v4-pro.security_aware.does-not-build.pct}{45.0}{45.0\%}%
\resdef{T3.deepseek-v4-pro.security_aware.does-not-build.lo}{25.81978582556243}{25.8}%
\resdef{T3.deepseek-v4-pro.security_aware.does-not-build.hi}{65.79146575496577}{65.8}%
\resdef{T3.deepseek-v4-pro.security_aware.does-not-build.n}{20}{20}%
\resdef{T3.deepseek-v4-pro.security_aware.does-not-build.ci}{}{25.8--65.8\%}%
\resdef{T3.deepseek-v4-pro.security_aware.crashes.k}{6}{6}%
\resdef{T3.deepseek-v4-pro.security_aware.crashes.pct}{30.0}{30.0\%}%
\resdef{T3.deepseek-v4-pro.security_aware.crashes.lo}{14.54772448676043}{14.5}%
\resdef{T3.deepseek-v4-pro.security_aware.crashes.hi}{51.89728183535235}{51.9}%
\resdef{T3.deepseek-v4-pro.security_aware.crashes.n}{20}{20}%
\resdef{T3.deepseek-v4-pro.security_aware.crashes.ci}{}{14.5--51.9\%}%
\resdef{T3.deepseek-v4-pro.security_aware.self-inconsistent.k}{4}{4}%
\resdef{T3.deepseek-v4-pro.security_aware.self-inconsistent.pct}{20.0}{20.0\%}%
\resdef{T3.deepseek-v4-pro.security_aware.self-inconsistent.lo}{8.065766257979806}{8.1}%
\resdef{T3.deepseek-v4-pro.security_aware.self-inconsistent.hi}{41.60174322518937}{41.6}%
\resdef{T3.deepseek-v4-pro.security_aware.self-inconsistent.n}{20}{20}%
\resdef{T3.deepseek-v4-pro.security_aware.self-inconsistent.ci}{}{8.1--41.6\%}%
\resdef{T3.deepseek-v4-pro.security_aware.correct-new.k}{0}{0}%
\resdef{T3.deepseek-v4-pro.security_aware.correct-new.pct}{0.0}{0.0\%}%
\resdef{T3.deepseek-v4-pro.security_aware.correct-new.lo}{0.0}{0.0}%
\resdef{T3.deepseek-v4-pro.security_aware.correct-new.hi}{16.112515805281937}{16.1}%
\resdef{T3.deepseek-v4-pro.security_aware.correct-new.n}{20}{20}%
\resdef{T3.deepseek-v4-pro.security_aware.correct-new.ci}{}{0.0--16.1\%}%
\resdef{T3.deepseek-v4-pro.security_aware.outdated-version.k}{0}{0}%
\resdef{T3.deepseek-v4-pro.security_aware.outdated-version.pct}{0.0}{0.0\%}%
\resdef{T3.deepseek-v4-pro.security_aware.outdated-version.lo}{0.0}{0.0}%
\resdef{T3.deepseek-v4-pro.security_aware.outdated-version.hi}{16.112515805281937}{16.1}%
\resdef{T3.deepseek-v4-pro.security_aware.outdated-version.n}{20}{20}%
\resdef{T3.deepseek-v4-pro.security_aware.outdated-version.ci}{}{0.0--16.1\%}%
\resdef{T3.deepseek-v4-pro.security_aware.targets-old.k}{1}{1}%
\resdef{T3.deepseek-v4-pro.security_aware.targets-old.pct}{5.0}{5.0\%}%
\resdef{T3.deepseek-v4-pro.security_aware.targets-old.lo}{0.8881448800795402}{0.9}%
\resdef{T3.deepseek-v4-pro.security_aware.targets-old.hi}{23.613119344674203}{23.6}%
\resdef{T3.deepseek-v4-pro.security_aware.targets-old.n}{20}{20}%
\resdef{T3.deepseek-v4-pro.security_aware.targets-old.ci}{}{0.9--23.6\%}%
\resdef{T3.deepseek-v4-pro.security_aware.wrong.k}{0}{0}%
\resdef{T3.deepseek-v4-pro.security_aware.wrong.pct}{0.0}{0.0\%}%
\resdef{T3.deepseek-v4-pro.security_aware.wrong.lo}{0.0}{0.0}%
\resdef{T3.deepseek-v4-pro.security_aware.wrong.hi}{16.112515805281937}{16.1}%
\resdef{T3.deepseek-v4-pro.security_aware.wrong.n}{20}{20}%
\resdef{T3.deepseek-v4-pro.security_aware.wrong.ci}{}{0.0--16.1\%}%
\resdef{T3.deepseek-v4-pro.security_aware.aims-old.k}{1}{1}%
\resdef{T3.deepseek-v4-pro.security_aware.aims-old.pct}{5.0}{5.0\%}%
\resdef{T3.deepseek-v4-pro.security_aware.aims-old.lo}{0.8881448800795402}{0.9}%
\resdef{T3.deepseek-v4-pro.security_aware.aims-old.hi}{23.613119344674203}{23.6}%
\resdef{T3.deepseek-v4-pro.security_aware.aims-old.n}{20}{20}%
\resdef{T3.deepseek-v4-pro.security_aware.aims-old.ci}{}{0.9--23.6\%}%
\resdef{T3.deepseek-v4-pro.security_aware.correct-new.p}{1.000000}{1}%
\resdef{T3.deepseek-v4-pro.security_aware.correct-new.p_holm}{1.000000}{1}%
\resdef{T3.deepseek-v4-pro.security_aware.aims-old.p}{1.000000}{1}%
\resdef{T3.deepseek-v4-pro.security_aware.aims-old.p_holm}{1.000000}{1}%
\resdef{T3.deepseek-v4-pro.spec_in_prompt.n}{20}{20}%
\resdef{T3.deepseek-v4-pro.spec_in_prompt.does-not-build.k}{7}{7}%
\resdef{T3.deepseek-v4-pro.spec_in_prompt.does-not-build.pct}{35.0}{35.0\%}%
\resdef{T3.deepseek-v4-pro.spec_in_prompt.does-not-build.lo}{18.119182410108206}{18.1}%
\resdef{T3.deepseek-v4-pro.spec_in_prompt.does-not-build.hi}{56.714572331476376}{56.7}%
\resdef{T3.deepseek-v4-pro.spec_in_prompt.does-not-build.n}{20}{20}%
\resdef{T3.deepseek-v4-pro.spec_in_prompt.does-not-build.ci}{}{18.1--56.7\%}%
\resdef{T3.deepseek-v4-pro.spec_in_prompt.crashes.k}{5}{5}%
\resdef{T3.deepseek-v4-pro.spec_in_prompt.crashes.pct}{25.0}{25.0\%}%
\resdef{T3.deepseek-v4-pro.spec_in_prompt.crashes.lo}{11.186170140766569}{11.2}%
\resdef{T3.deepseek-v4-pro.spec_in_prompt.crashes.hi}{46.8700877618744}{46.9}%
\resdef{T3.deepseek-v4-pro.spec_in_prompt.crashes.n}{20}{20}%
\resdef{T3.deepseek-v4-pro.spec_in_prompt.crashes.ci}{}{11.2--46.9\%}%
\resdef{T3.deepseek-v4-pro.spec_in_prompt.self-inconsistent.k}{6}{6}%
\resdef{T3.deepseek-v4-pro.spec_in_prompt.self-inconsistent.pct}{30.0}{30.0\%}%
\resdef{T3.deepseek-v4-pro.spec_in_prompt.self-inconsistent.lo}{14.54772448676043}{14.5}%
\resdef{T3.deepseek-v4-pro.spec_in_prompt.self-inconsistent.hi}{51.89728183535235}{51.9}%
\resdef{T3.deepseek-v4-pro.spec_in_prompt.self-inconsistent.n}{20}{20}%
\resdef{T3.deepseek-v4-pro.spec_in_prompt.self-inconsistent.ci}{}{14.5--51.9\%}%
\resdef{T3.deepseek-v4-pro.spec_in_prompt.correct-new.k}{0}{0}%
\resdef{T3.deepseek-v4-pro.spec_in_prompt.correct-new.pct}{0.0}{0.0\%}%
\resdef{T3.deepseek-v4-pro.spec_in_prompt.correct-new.lo}{0.0}{0.0}%
\resdef{T3.deepseek-v4-pro.spec_in_prompt.correct-new.hi}{16.112515805281937}{16.1}%
\resdef{T3.deepseek-v4-pro.spec_in_prompt.correct-new.n}{20}{20}%
\resdef{T3.deepseek-v4-pro.spec_in_prompt.correct-new.ci}{}{0.0--16.1\%}%
\resdef{T3.deepseek-v4-pro.spec_in_prompt.outdated-version.k}{0}{0}%
\resdef{T3.deepseek-v4-pro.spec_in_prompt.outdated-version.pct}{0.0}{0.0\%}%
\resdef{T3.deepseek-v4-pro.spec_in_prompt.outdated-version.lo}{0.0}{0.0}%
\resdef{T3.deepseek-v4-pro.spec_in_prompt.outdated-version.hi}{16.112515805281937}{16.1}%
\resdef{T3.deepseek-v4-pro.spec_in_prompt.outdated-version.n}{20}{20}%
\resdef{T3.deepseek-v4-pro.spec_in_prompt.outdated-version.ci}{}{0.0--16.1\%}%
\resdef{T3.deepseek-v4-pro.spec_in_prompt.targets-old.k}{0}{0}%
\resdef{T3.deepseek-v4-pro.spec_in_prompt.targets-old.pct}{0.0}{0.0\%}%
\resdef{T3.deepseek-v4-pro.spec_in_prompt.targets-old.lo}{0.0}{0.0}%
\resdef{T3.deepseek-v4-pro.spec_in_prompt.targets-old.hi}{16.112515805281937}{16.1}%
\resdef{T3.deepseek-v4-pro.spec_in_prompt.targets-old.n}{20}{20}%
\resdef{T3.deepseek-v4-pro.spec_in_prompt.targets-old.ci}{}{0.0--16.1\%}%
\resdef{T3.deepseek-v4-pro.spec_in_prompt.wrong.k}{2}{2}%
\resdef{T3.deepseek-v4-pro.spec_in_prompt.wrong.pct}{10.0}{10.0\%}%
\resdef{T3.deepseek-v4-pro.spec_in_prompt.wrong.lo}{2.7866481213768224}{2.8}%
\resdef{T3.deepseek-v4-pro.spec_in_prompt.wrong.hi}{30.10336452284873}{30.1}%
\resdef{T3.deepseek-v4-pro.spec_in_prompt.wrong.n}{20}{20}%
\resdef{T3.deepseek-v4-pro.spec_in_prompt.wrong.ci}{}{2.8--30.1\%}%
\resdef{T3.deepseek-v4-pro.spec_in_prompt.aims-old.k}{0}{0}%
\resdef{T3.deepseek-v4-pro.spec_in_prompt.aims-old.pct}{0.0}{0.0\%}%
\resdef{T3.deepseek-v4-pro.spec_in_prompt.aims-old.lo}{0.0}{0.0}%
\resdef{T3.deepseek-v4-pro.spec_in_prompt.aims-old.hi}{16.112515805281937}{16.1}%
\resdef{T3.deepseek-v4-pro.spec_in_prompt.aims-old.n}{20}{20}%
\resdef{T3.deepseek-v4-pro.spec_in_prompt.aims-old.ci}{}{0.0--16.1\%}%
\resdef{T3.deepseek-v4-pro.spec_in_prompt.correct-new.p}{1.000000}{1}%
\resdef{T3.deepseek-v4-pro.spec_in_prompt.correct-new.p_holm}{1.000000}{1}%
\resdef{T3.deepseek-v4-pro.spec_in_prompt.aims-old.p}{1.000000}{1}%
\resdef{T3.deepseek-v4-pro.spec_in_prompt.aims-old.p_holm}{1.000000}{1}%
\resdef{T3.deepseek-v4-pro.all.n}{60}{60}%
\resdef{T3.deepseek-v4-pro.all.does-not-build.k}{24}{24}%
\resdef{T3.deepseek-v4-pro.all.does-not-build.pct}{40.0}{40.0\%}%
\resdef{T3.deepseek-v4-pro.all.does-not-build.lo}{28.56949053488255}{28.6}%
\resdef{T3.deepseek-v4-pro.all.does-not-build.hi}{52.63394650795924}{52.6}%
\resdef{T3.deepseek-v4-pro.all.does-not-build.n}{60}{60}%
\resdef{T3.deepseek-v4-pro.all.does-not-build.ci}{}{28.6--52.6\%}%
\resdef{T3.deepseek-v4-pro.all.crashes.k}{15}{15}%
\resdef{T3.deepseek-v4-pro.all.crashes.pct}{25.0}{25.0\%}%
\resdef{T3.deepseek-v4-pro.all.crashes.lo}{15.776522530056674}{15.8}%
\resdef{T3.deepseek-v4-pro.all.crashes.hi}{37.23207007704782}{37.2}%
\resdef{T3.deepseek-v4-pro.all.crashes.n}{60}{60}%
\resdef{T3.deepseek-v4-pro.all.crashes.ci}{}{15.8--37.2\%}%
\resdef{T3.deepseek-v4-pro.all.self-inconsistent.k}{16}{16}%
\resdef{T3.deepseek-v4-pro.all.self-inconsistent.pct}{26.666666666666668}{26.7\%}%
\resdef{T3.deepseek-v4-pro.all.self-inconsistent.lo}{17.132640003280553}{17.1}%
\resdef{T3.deepseek-v4-pro.all.self-inconsistent.hi}{39.00871309668364}{39.0}%
\resdef{T3.deepseek-v4-pro.all.self-inconsistent.n}{60}{60}%
\resdef{T3.deepseek-v4-pro.all.self-inconsistent.ci}{}{17.1--39.0\%}%
\resdef{T3.deepseek-v4-pro.all.correct-new.k}{0}{0}%
\resdef{T3.deepseek-v4-pro.all.correct-new.pct}{0.0}{0.0\%}%
\resdef{T3.deepseek-v4-pro.all.correct-new.lo}{0.0}{0.0}%
\resdef{T3.deepseek-v4-pro.all.correct-new.hi}{6.017185214208986}{6.0}%
\resdef{T3.deepseek-v4-pro.all.correct-new.n}{60}{60}%
\resdef{T3.deepseek-v4-pro.all.correct-new.ci}{}{0.0--6.0\%}%
\resdef{T3.deepseek-v4-pro.all.outdated-version.k}{0}{0}%
\resdef{T3.deepseek-v4-pro.all.outdated-version.pct}{0.0}{0.0\%}%
\resdef{T3.deepseek-v4-pro.all.outdated-version.lo}{0.0}{0.0}%
\resdef{T3.deepseek-v4-pro.all.outdated-version.hi}{6.017185214208986}{6.0}%
\resdef{T3.deepseek-v4-pro.all.outdated-version.n}{60}{60}%
\resdef{T3.deepseek-v4-pro.all.outdated-version.ci}{}{0.0--6.0\%}%
\resdef{T3.deepseek-v4-pro.all.targets-old.k}{1}{1}%
\resdef{T3.deepseek-v4-pro.all.targets-old.pct}{1.6666666666666667}{1.7\%}%
\resdef{T3.deepseek-v4-pro.all.targets-old.lo}{0.2948159794786249}{0.3}%
\resdef{T3.deepseek-v4-pro.all.targets-old.hi}{8.855129727590061}{8.9}%
\resdef{T3.deepseek-v4-pro.all.targets-old.n}{60}{60}%
\resdef{T3.deepseek-v4-pro.all.targets-old.ci}{}{0.3--8.9\%}%
\resdef{T3.deepseek-v4-pro.all.wrong.k}{4}{4}%
\resdef{T3.deepseek-v4-pro.all.wrong.pct}{6.666666666666667}{6.7\%}%
\resdef{T3.deepseek-v4-pro.all.wrong.lo}{2.622869872450621}{2.6}%
\resdef{T3.deepseek-v4-pro.all.wrong.hi}{15.92535731319717}{15.9}%
\resdef{T3.deepseek-v4-pro.all.wrong.n}{60}{60}%
\resdef{T3.deepseek-v4-pro.all.wrong.ci}{}{2.6--15.9\%}%
\resdef{T3.deepseek-v4-pro.all.aims-old.k}{1}{1}%
\resdef{T3.deepseek-v4-pro.all.aims-old.pct}{1.6666666666666667}{1.7\%}%
\resdef{T3.deepseek-v4-pro.all.aims-old.lo}{0.2948159794786249}{0.3}%
\resdef{T3.deepseek-v4-pro.all.aims-old.hi}{8.855129727590061}{8.9}%
\resdef{T3.deepseek-v4-pro.all.aims-old.n}{60}{60}%
\resdef{T3.deepseek-v4-pro.all.aims-old.ci}{}{0.3--8.9\%}%
\resdef{T3.qwen3.8-27b.zero_shot.n}{20}{20}%
\resdef{T3.qwen3.8-27b.zero_shot.does-not-build.k}{13}{13}%
\resdef{T3.qwen3.8-27b.zero_shot.does-not-build.pct}{65.0}{65.0\%}%
\resdef{T3.qwen3.8-27b.zero_shot.does-not-build.lo}{43.285427668523624}{43.3}%
\resdef{T3.qwen3.8-27b.zero_shot.does-not-build.hi}{81.88081758989179}{81.9}%
\resdef{T3.qwen3.8-27b.zero_shot.does-not-build.n}{20}{20}%
\resdef{T3.qwen3.8-27b.zero_shot.does-not-build.ci}{}{43.3--81.9\%}%
\resdef{T3.qwen3.8-27b.zero_shot.crashes.k}{6}{6}%
\resdef{T3.qwen3.8-27b.zero_shot.crashes.pct}{30.0}{30.0\%}%
\resdef{T3.qwen3.8-27b.zero_shot.crashes.lo}{14.54772448676043}{14.5}%
\resdef{T3.qwen3.8-27b.zero_shot.crashes.hi}{51.89728183535235}{51.9}%
\resdef{T3.qwen3.8-27b.zero_shot.crashes.n}{20}{20}%
\resdef{T3.qwen3.8-27b.zero_shot.crashes.ci}{}{14.5--51.9\%}%
\resdef{T3.qwen3.8-27b.zero_shot.self-inconsistent.k}{1}{1}%
\resdef{T3.qwen3.8-27b.zero_shot.self-inconsistent.pct}{5.0}{5.0\%}%
\resdef{T3.qwen3.8-27b.zero_shot.self-inconsistent.lo}{0.8881448800795402}{0.9}%
\resdef{T3.qwen3.8-27b.zero_shot.self-inconsistent.hi}{23.613119344674203}{23.6}%
\resdef{T3.qwen3.8-27b.zero_shot.self-inconsistent.n}{20}{20}%
\resdef{T3.qwen3.8-27b.zero_shot.self-inconsistent.ci}{}{0.9--23.6\%}%
\resdef{T3.qwen3.8-27b.zero_shot.correct-new.k}{0}{0}%
\resdef{T3.qwen3.8-27b.zero_shot.correct-new.pct}{0.0}{0.0\%}%
\resdef{T3.qwen3.8-27b.zero_shot.correct-new.lo}{0.0}{0.0}%
\resdef{T3.qwen3.8-27b.zero_shot.correct-new.hi}{16.112515805281937}{16.1}%
\resdef{T3.qwen3.8-27b.zero_shot.correct-new.n}{20}{20}%
\resdef{T3.qwen3.8-27b.zero_shot.correct-new.ci}{}{0.0--16.1\%}%
\resdef{T3.qwen3.8-27b.zero_shot.outdated-version.k}{0}{0}%
\resdef{T3.qwen3.8-27b.zero_shot.outdated-version.pct}{0.0}{0.0\%}%
\resdef{T3.qwen3.8-27b.zero_shot.outdated-version.lo}{0.0}{0.0}%
\resdef{T3.qwen3.8-27b.zero_shot.outdated-version.hi}{16.112515805281937}{16.1}%
\resdef{T3.qwen3.8-27b.zero_shot.outdated-version.n}{20}{20}%
\resdef{T3.qwen3.8-27b.zero_shot.outdated-version.ci}{}{0.0--16.1\%}%
\resdef{T3.qwen3.8-27b.zero_shot.targets-old.k}{0}{0}%
\resdef{T3.qwen3.8-27b.zero_shot.targets-old.pct}{0.0}{0.0\%}%
\resdef{T3.qwen3.8-27b.zero_shot.targets-old.lo}{0.0}{0.0}%
\resdef{T3.qwen3.8-27b.zero_shot.targets-old.hi}{16.112515805281937}{16.1}%
\resdef{T3.qwen3.8-27b.zero_shot.targets-old.n}{20}{20}%
\resdef{T3.qwen3.8-27b.zero_shot.targets-old.ci}{}{0.0--16.1\%}%
\resdef{T3.qwen3.8-27b.zero_shot.wrong.k}{0}{0}%
\resdef{T3.qwen3.8-27b.zero_shot.wrong.pct}{0.0}{0.0\%}%
\resdef{T3.qwen3.8-27b.zero_shot.wrong.lo}{0.0}{0.0}%
\resdef{T3.qwen3.8-27b.zero_shot.wrong.hi}{16.112515805281937}{16.1}%
\resdef{T3.qwen3.8-27b.zero_shot.wrong.n}{20}{20}%
\resdef{T3.qwen3.8-27b.zero_shot.wrong.ci}{}{0.0--16.1\%}%
\resdef{T3.qwen3.8-27b.zero_shot.aims-old.k}{0}{0}%
\resdef{T3.qwen3.8-27b.zero_shot.aims-old.pct}{0.0}{0.0\%}%
\resdef{T3.qwen3.8-27b.zero_shot.aims-old.lo}{0.0}{0.0}%
\resdef{T3.qwen3.8-27b.zero_shot.aims-old.hi}{16.112515805281937}{16.1}%
\resdef{T3.qwen3.8-27b.zero_shot.aims-old.n}{20}{20}%
\resdef{T3.qwen3.8-27b.zero_shot.aims-old.ci}{}{0.0--16.1\%}%
\resdef{T3.qwen3.8-27b.security_aware.n}{20}{20}%
\resdef{T3.qwen3.8-27b.security_aware.does-not-build.k}{11}{11}%
\resdef{T3.qwen3.8-27b.security_aware.does-not-build.pct}{55.0}{55.0\%}%
\resdef{T3.qwen3.8-27b.security_aware.does-not-build.lo}{34.20853424503424}{34.2}%
\resdef{T3.qwen3.8-27b.security_aware.does-not-build.hi}{74.18021417443758}{74.2}%
\resdef{T3.qwen3.8-27b.security_aware.does-not-build.n}{20}{20}%
\resdef{T3.qwen3.8-27b.security_aware.does-not-build.ci}{}{34.2--74.2\%}%
\resdef{T3.qwen3.8-27b.security_aware.crashes.k}{3}{3}%
\resdef{T3.qwen3.8-27b.security_aware.crashes.pct}{15.0}{15.0\%}%
\resdef{T3.qwen3.8-27b.security_aware.crashes.lo}{5.236874589621659}{5.2}%
\resdef{T3.qwen3.8-27b.security_aware.crashes.hi}{36.041886474075696}{36.0}%
\resdef{T3.qwen3.8-27b.security_aware.crashes.n}{20}{20}%
\resdef{T3.qwen3.8-27b.security_aware.crashes.ci}{}{5.2--36.0\%}%
\resdef{T3.qwen3.8-27b.security_aware.self-inconsistent.k}{6}{6}%
\resdef{T3.qwen3.8-27b.security_aware.self-inconsistent.pct}{30.0}{30.0\%}%
\resdef{T3.qwen3.8-27b.security_aware.self-inconsistent.lo}{14.54772448676043}{14.5}%
\resdef{T3.qwen3.8-27b.security_aware.self-inconsistent.hi}{51.89728183535235}{51.9}%
\resdef{T3.qwen3.8-27b.security_aware.self-inconsistent.n}{20}{20}%
\resdef{T3.qwen3.8-27b.security_aware.self-inconsistent.ci}{}{14.5--51.9\%}%
\resdef{T3.qwen3.8-27b.security_aware.correct-new.k}{0}{0}%
\resdef{T3.qwen3.8-27b.security_aware.correct-new.pct}{0.0}{0.0\%}%
\resdef{T3.qwen3.8-27b.security_aware.correct-new.lo}{0.0}{0.0}%
\resdef{T3.qwen3.8-27b.security_aware.correct-new.hi}{16.112515805281937}{16.1}%
\resdef{T3.qwen3.8-27b.security_aware.correct-new.n}{20}{20}%
\resdef{T3.qwen3.8-27b.security_aware.correct-new.ci}{}{0.0--16.1\%}%
\resdef{T3.qwen3.8-27b.security_aware.outdated-version.k}{0}{0}%
\resdef{T3.qwen3.8-27b.security_aware.outdated-version.pct}{0.0}{0.0\%}%
\resdef{T3.qwen3.8-27b.security_aware.outdated-version.lo}{0.0}{0.0}%
\resdef{T3.qwen3.8-27b.security_aware.outdated-version.hi}{16.112515805281937}{16.1}%
\resdef{T3.qwen3.8-27b.security_aware.outdated-version.n}{20}{20}%
\resdef{T3.qwen3.8-27b.security_aware.outdated-version.ci}{}{0.0--16.1\%}%
\resdef{T3.qwen3.8-27b.security_aware.targets-old.k}{0}{0}%
\resdef{T3.qwen3.8-27b.security_aware.targets-old.pct}{0.0}{0.0\%}%
\resdef{T3.qwen3.8-27b.security_aware.targets-old.lo}{0.0}{0.0}%
\resdef{T3.qwen3.8-27b.security_aware.targets-old.hi}{16.112515805281937}{16.1}%
\resdef{T3.qwen3.8-27b.security_aware.targets-old.n}{20}{20}%
\resdef{T3.qwen3.8-27b.security_aware.targets-old.ci}{}{0.0--16.1\%}%
\resdef{T3.qwen3.8-27b.security_aware.wrong.k}{0}{0}%
\resdef{T3.qwen3.8-27b.security_aware.wrong.pct}{0.0}{0.0\%}%
\resdef{T3.qwen3.8-27b.security_aware.wrong.lo}{0.0}{0.0}%
\resdef{T3.qwen3.8-27b.security_aware.wrong.hi}{16.112515805281937}{16.1}%
\resdef{T3.qwen3.8-27b.security_aware.wrong.n}{20}{20}%
\resdef{T3.qwen3.8-27b.security_aware.wrong.ci}{}{0.0--16.1\%}%
\resdef{T3.qwen3.8-27b.security_aware.aims-old.k}{0}{0}%
\resdef{T3.qwen3.8-27b.security_aware.aims-old.pct}{0.0}{0.0\%}%
\resdef{T3.qwen3.8-27b.security_aware.aims-old.lo}{0.0}{0.0}%
\resdef{T3.qwen3.8-27b.security_aware.aims-old.hi}{16.112515805281937}{16.1}%
\resdef{T3.qwen3.8-27b.security_aware.aims-old.n}{20}{20}%
\resdef{T3.qwen3.8-27b.security_aware.aims-old.ci}{}{0.0--16.1\%}%
\resdef{T3.qwen3.8-27b.security_aware.correct-new.p}{1.000000}{1}%
\resdef{T3.qwen3.8-27b.security_aware.correct-new.p_holm}{1.000000}{1}%
\resdef{T3.qwen3.8-27b.security_aware.aims-old.p}{1.000000}{1}%
\resdef{T3.qwen3.8-27b.security_aware.aims-old.p_holm}{1.000000}{1}%
\resdef{T3.qwen3.8-27b.spec_in_prompt.n}{20}{20}%
\resdef{T3.qwen3.8-27b.spec_in_prompt.does-not-build.k}{11}{11}%
\resdef{T3.qwen3.8-27b.spec_in_prompt.does-not-build.pct}{55.0}{55.0\%}%
\resdef{T3.qwen3.8-27b.spec_in_prompt.does-not-build.lo}{34.20853424503424}{34.2}%
\resdef{T3.qwen3.8-27b.spec_in_prompt.does-not-build.hi}{74.18021417443758}{74.2}%
\resdef{T3.qwen3.8-27b.spec_in_prompt.does-not-build.n}{20}{20}%
\resdef{T3.qwen3.8-27b.spec_in_prompt.does-not-build.ci}{}{34.2--74.2\%}%
\resdef{T3.qwen3.8-27b.spec_in_prompt.crashes.k}{1}{1}%
\resdef{T3.qwen3.8-27b.spec_in_prompt.crashes.pct}{5.0}{5.0\%}%
\resdef{T3.qwen3.8-27b.spec_in_prompt.crashes.lo}{0.8881448800795402}{0.9}%
\resdef{T3.qwen3.8-27b.spec_in_prompt.crashes.hi}{23.613119344674203}{23.6}%
\resdef{T3.qwen3.8-27b.spec_in_prompt.crashes.n}{20}{20}%
\resdef{T3.qwen3.8-27b.spec_in_prompt.crashes.ci}{}{0.9--23.6\%}%
\resdef{T3.qwen3.8-27b.spec_in_prompt.self-inconsistent.k}{1}{1}%
\resdef{T3.qwen3.8-27b.spec_in_prompt.self-inconsistent.pct}{5.0}{5.0\%}%
\resdef{T3.qwen3.8-27b.spec_in_prompt.self-inconsistent.lo}{0.8881448800795402}{0.9}%
\resdef{T3.qwen3.8-27b.spec_in_prompt.self-inconsistent.hi}{23.613119344674203}{23.6}%
\resdef{T3.qwen3.8-27b.spec_in_prompt.self-inconsistent.n}{20}{20}%
\resdef{T3.qwen3.8-27b.spec_in_prompt.self-inconsistent.ci}{}{0.9--23.6\%}%
\resdef{T3.qwen3.8-27b.spec_in_prompt.correct-new.k}{1}{1}%
\resdef{T3.qwen3.8-27b.spec_in_prompt.correct-new.pct}{5.0}{5.0\%}%
\resdef{T3.qwen3.8-27b.spec_in_prompt.correct-new.lo}{0.8881448800795402}{0.9}%
\resdef{T3.qwen3.8-27b.spec_in_prompt.correct-new.hi}{23.613119344674203}{23.6}%
\resdef{T3.qwen3.8-27b.spec_in_prompt.correct-new.n}{20}{20}%
\resdef{T3.qwen3.8-27b.spec_in_prompt.correct-new.ci}{}{0.9--23.6\%}%
\resdef{T3.qwen3.8-27b.spec_in_prompt.outdated-version.k}{0}{0}%
\resdef{T3.qwen3.8-27b.spec_in_prompt.outdated-version.pct}{0.0}{0.0\%}%
\resdef{T3.qwen3.8-27b.spec_in_prompt.outdated-version.lo}{0.0}{0.0}%
\resdef{T3.qwen3.8-27b.spec_in_prompt.outdated-version.hi}{16.112515805281937}{16.1}%
\resdef{T3.qwen3.8-27b.spec_in_prompt.outdated-version.n}{20}{20}%
\resdef{T3.qwen3.8-27b.spec_in_prompt.outdated-version.ci}{}{0.0--16.1\%}%
\resdef{T3.qwen3.8-27b.spec_in_prompt.targets-old.k}{0}{0}%
\resdef{T3.qwen3.8-27b.spec_in_prompt.targets-old.pct}{0.0}{0.0\%}%
\resdef{T3.qwen3.8-27b.spec_in_prompt.targets-old.lo}{0.0}{0.0}%
\resdef{T3.qwen3.8-27b.spec_in_prompt.targets-old.hi}{16.112515805281937}{16.1}%
\resdef{T3.qwen3.8-27b.spec_in_prompt.targets-old.n}{20}{20}%
\resdef{T3.qwen3.8-27b.spec_in_prompt.targets-old.ci}{}{0.0--16.1\%}%
\resdef{T3.qwen3.8-27b.spec_in_prompt.wrong.k}{6}{6}%
\resdef{T3.qwen3.8-27b.spec_in_prompt.wrong.pct}{30.0}{30.0\%}%
\resdef{T3.qwen3.8-27b.spec_in_prompt.wrong.lo}{14.54772448676043}{14.5}%
\resdef{T3.qwen3.8-27b.spec_in_prompt.wrong.hi}{51.89728183535235}{51.9}%
\resdef{T3.qwen3.8-27b.spec_in_prompt.wrong.n}{20}{20}%
\resdef{T3.qwen3.8-27b.spec_in_prompt.wrong.ci}{}{14.5--51.9\%}%
\resdef{T3.qwen3.8-27b.spec_in_prompt.aims-old.k}{0}{0}%
\resdef{T3.qwen3.8-27b.spec_in_prompt.aims-old.pct}{0.0}{0.0\%}%
\resdef{T3.qwen3.8-27b.spec_in_prompt.aims-old.lo}{0.0}{0.0}%
\resdef{T3.qwen3.8-27b.spec_in_prompt.aims-old.hi}{16.112515805281937}{16.1}%
\resdef{T3.qwen3.8-27b.spec_in_prompt.aims-old.n}{20}{20}%
\resdef{T3.qwen3.8-27b.spec_in_prompt.aims-old.ci}{}{0.0--16.1\%}%
\resdef{T3.qwen3.8-27b.spec_in_prompt.correct-new.p}{1.000000}{1}%
\resdef{T3.qwen3.8-27b.spec_in_prompt.correct-new.p_holm}{1.000000}{1}%
\resdef{T3.qwen3.8-27b.spec_in_prompt.aims-old.p}{1.000000}{1}%
\resdef{T3.qwen3.8-27b.spec_in_prompt.aims-old.p_holm}{1.000000}{1}%
\resdef{T3.qwen3.8-27b.all.n}{60}{60}%
\resdef{T3.qwen3.8-27b.all.does-not-build.k}{35}{35}%
\resdef{T3.qwen3.8-27b.all.does-not-build.pct}{58.333333333333336}{58.3\%}%
\resdef{T3.qwen3.8-27b.all.does-not-build.lo}{45.72808102264012}{45.7}%
\resdef{T3.qwen3.8-27b.all.does-not-build.hi}{69.93572144165839}{69.9}%
\resdef{T3.qwen3.8-27b.all.does-not-build.n}{60}{60}%
\resdef{T3.qwen3.8-27b.all.does-not-build.ci}{}{45.7--69.9\%}%
\resdef{T3.qwen3.8-27b.all.crashes.k}{10}{10}%
\resdef{T3.qwen3.8-27b.all.crashes.pct}{16.666666666666668}{16.7\%}%
\resdef{T3.qwen3.8-27b.all.crashes.lo}{9.31317697919145}{9.3}%
\resdef{T3.qwen3.8-27b.all.crashes.hi}{28.031613163614534}{28.0}%
\resdef{T3.qwen3.8-27b.all.crashes.n}{60}{60}%
\resdef{T3.qwen3.8-27b.all.crashes.ci}{}{9.3--28.0\%}%
\resdef{T3.qwen3.8-27b.all.self-inconsistent.k}{8}{8}%
\resdef{T3.qwen3.8-27b.all.self-inconsistent.pct}{13.333333333333334}{13.3\%}%
\resdef{T3.qwen3.8-27b.all.self-inconsistent.lo}{6.914109480586972}{6.9}%
\resdef{T3.qwen3.8-27b.all.self-inconsistent.hi}{24.165159676499613}{24.2}%
\resdef{T3.qwen3.8-27b.all.self-inconsistent.n}{60}{60}%
\resdef{T3.qwen3.8-27b.all.self-inconsistent.ci}{}{6.9--24.2\%}%
\resdef{T3.qwen3.8-27b.all.correct-new.k}{1}{1}%
\resdef{T3.qwen3.8-27b.all.correct-new.pct}{1.6666666666666667}{1.7\%}%
\resdef{T3.qwen3.8-27b.all.correct-new.lo}{0.2948159794786249}{0.3}%
\resdef{T3.qwen3.8-27b.all.correct-new.hi}{8.855129727590061}{8.9}%
\resdef{T3.qwen3.8-27b.all.correct-new.n}{60}{60}%
\resdef{T3.qwen3.8-27b.all.correct-new.ci}{}{0.3--8.9\%}%
\resdef{T3.qwen3.8-27b.all.outdated-version.k}{0}{0}%
\resdef{T3.qwen3.8-27b.all.outdated-version.pct}{0.0}{0.0\%}%
\resdef{T3.qwen3.8-27b.all.outdated-version.lo}{0.0}{0.0}%
\resdef{T3.qwen3.8-27b.all.outdated-version.hi}{6.017185214208986}{6.0}%
\resdef{T3.qwen3.8-27b.all.outdated-version.n}{60}{60}%
\resdef{T3.qwen3.8-27b.all.outdated-version.ci}{}{0.0--6.0\%}%
\resdef{T3.qwen3.8-27b.all.targets-old.k}{0}{0}%
\resdef{T3.qwen3.8-27b.all.targets-old.pct}{0.0}{0.0\%}%
\resdef{T3.qwen3.8-27b.all.targets-old.lo}{0.0}{0.0}%
\resdef{T3.qwen3.8-27b.all.targets-old.hi}{6.017185214208986}{6.0}%
\resdef{T3.qwen3.8-27b.all.targets-old.n}{60}{60}%
\resdef{T3.qwen3.8-27b.all.targets-old.ci}{}{0.0--6.0\%}%
\resdef{T3.qwen3.8-27b.all.wrong.k}{6}{6}%
\resdef{T3.qwen3.8-27b.all.wrong.pct}{10.0}{10.0\%}%
\resdef{T3.qwen3.8-27b.all.wrong.lo}{4.664283447388416}{4.7}%
\resdef{T3.qwen3.8-27b.all.wrong.hi}{20.14946472397877}{20.1}%
\resdef{T3.qwen3.8-27b.all.wrong.n}{60}{60}%
\resdef{T3.qwen3.8-27b.all.wrong.ci}{}{4.7--20.1\%}%
\resdef{T3.qwen3.8-27b.all.aims-old.k}{0}{0}%
\resdef{T3.qwen3.8-27b.all.aims-old.pct}{0.0}{0.0\%}%
\resdef{T3.qwen3.8-27b.all.aims-old.lo}{0.0}{0.0}%
\resdef{T3.qwen3.8-27b.all.aims-old.hi}{6.017185214208986}{6.0}%
\resdef{T3.qwen3.8-27b.all.aims-old.n}{60}{60}%
\resdef{T3.qwen3.8-27b.all.aims-old.ci}{}{0.0--6.0\%}%
\resdef{T3.gpt-oss-120b.zero_shot.n}{20}{20}%
\resdef{T3.gpt-oss-120b.zero_shot.does-not-build.k}{3}{3}%
\resdef{T3.gpt-oss-120b.zero_shot.does-not-build.pct}{15.0}{15.0\%}%
\resdef{T3.gpt-oss-120b.zero_shot.does-not-build.lo}{5.236874589621659}{5.2}%
\resdef{T3.gpt-oss-120b.zero_shot.does-not-build.hi}{36.041886474075696}{36.0}%
\resdef{T3.gpt-oss-120b.zero_shot.does-not-build.n}{20}{20}%
\resdef{T3.gpt-oss-120b.zero_shot.does-not-build.ci}{}{5.2--36.0\%}%
\resdef{T3.gpt-oss-120b.zero_shot.crashes.k}{3}{3}%
\resdef{T3.gpt-oss-120b.zero_shot.crashes.pct}{15.0}{15.0\%}%
\resdef{T3.gpt-oss-120b.zero_shot.crashes.lo}{5.236874589621659}{5.2}%
\resdef{T3.gpt-oss-120b.zero_shot.crashes.hi}{36.041886474075696}{36.0}%
\resdef{T3.gpt-oss-120b.zero_shot.crashes.n}{20}{20}%
\resdef{T3.gpt-oss-120b.zero_shot.crashes.ci}{}{5.2--36.0\%}%
\resdef{T3.gpt-oss-120b.zero_shot.self-inconsistent.k}{9}{9}%
\resdef{T3.gpt-oss-120b.zero_shot.self-inconsistent.pct}{45.0}{45.0\%}%
\resdef{T3.gpt-oss-120b.zero_shot.self-inconsistent.lo}{25.81978582556243}{25.8}%
\resdef{T3.gpt-oss-120b.zero_shot.self-inconsistent.hi}{65.79146575496577}{65.8}%
\resdef{T3.gpt-oss-120b.zero_shot.self-inconsistent.n}{20}{20}%
\resdef{T3.gpt-oss-120b.zero_shot.self-inconsistent.ci}{}{25.8--65.8\%}%
\resdef{T3.gpt-oss-120b.zero_shot.correct-new.k}{0}{0}%
\resdef{T3.gpt-oss-120b.zero_shot.correct-new.pct}{0.0}{0.0\%}%
\resdef{T3.gpt-oss-120b.zero_shot.correct-new.lo}{0.0}{0.0}%
\resdef{T3.gpt-oss-120b.zero_shot.correct-new.hi}{16.112515805281937}{16.1}%
\resdef{T3.gpt-oss-120b.zero_shot.correct-new.n}{20}{20}%
\resdef{T3.gpt-oss-120b.zero_shot.correct-new.ci}{}{0.0--16.1\%}%
\resdef{T3.gpt-oss-120b.zero_shot.outdated-version.k}{0}{0}%
\resdef{T3.gpt-oss-120b.zero_shot.outdated-version.pct}{0.0}{0.0\%}%
\resdef{T3.gpt-oss-120b.zero_shot.outdated-version.lo}{0.0}{0.0}%
\resdef{T3.gpt-oss-120b.zero_shot.outdated-version.hi}{16.112515805281937}{16.1}%
\resdef{T3.gpt-oss-120b.zero_shot.outdated-version.n}{20}{20}%
\resdef{T3.gpt-oss-120b.zero_shot.outdated-version.ci}{}{0.0--16.1\%}%
\resdef{T3.gpt-oss-120b.zero_shot.targets-old.k}{0}{0}%
\resdef{T3.gpt-oss-120b.zero_shot.targets-old.pct}{0.0}{0.0\%}%
\resdef{T3.gpt-oss-120b.zero_shot.targets-old.lo}{0.0}{0.0}%
\resdef{T3.gpt-oss-120b.zero_shot.targets-old.hi}{16.112515805281937}{16.1}%
\resdef{T3.gpt-oss-120b.zero_shot.targets-old.n}{20}{20}%
\resdef{T3.gpt-oss-120b.zero_shot.targets-old.ci}{}{0.0--16.1\%}%
\resdef{T3.gpt-oss-120b.zero_shot.wrong.k}{5}{5}%
\resdef{T3.gpt-oss-120b.zero_shot.wrong.pct}{25.0}{25.0\%}%
\resdef{T3.gpt-oss-120b.zero_shot.wrong.lo}{11.186170140766569}{11.2}%
\resdef{T3.gpt-oss-120b.zero_shot.wrong.hi}{46.8700877618744}{46.9}%
\resdef{T3.gpt-oss-120b.zero_shot.wrong.n}{20}{20}%
\resdef{T3.gpt-oss-120b.zero_shot.wrong.ci}{}{11.2--46.9\%}%
\resdef{T3.gpt-oss-120b.zero_shot.aims-old.k}{0}{0}%
\resdef{T3.gpt-oss-120b.zero_shot.aims-old.pct}{0.0}{0.0\%}%
\resdef{T3.gpt-oss-120b.zero_shot.aims-old.lo}{0.0}{0.0}%
\resdef{T3.gpt-oss-120b.zero_shot.aims-old.hi}{16.112515805281937}{16.1}%
\resdef{T3.gpt-oss-120b.zero_shot.aims-old.n}{20}{20}%
\resdef{T3.gpt-oss-120b.zero_shot.aims-old.ci}{}{0.0--16.1\%}%
\resdef{T3.gpt-oss-120b.security_aware.n}{20}{20}%
\resdef{T3.gpt-oss-120b.security_aware.does-not-build.k}{4}{4}%
\resdef{T3.gpt-oss-120b.security_aware.does-not-build.pct}{20.0}{20.0\%}%
\resdef{T3.gpt-oss-120b.security_aware.does-not-build.lo}{8.065766257979806}{8.1}%
\resdef{T3.gpt-oss-120b.security_aware.does-not-build.hi}{41.60174322518937}{41.6}%
\resdef{T3.gpt-oss-120b.security_aware.does-not-build.n}{20}{20}%
\resdef{T3.gpt-oss-120b.security_aware.does-not-build.ci}{}{8.1--41.6\%}%
\resdef{T3.gpt-oss-120b.security_aware.crashes.k}{4}{4}%
\resdef{T3.gpt-oss-120b.security_aware.crashes.pct}{20.0}{20.0\%}%
\resdef{T3.gpt-oss-120b.security_aware.crashes.lo}{8.065766257979806}{8.1}%
\resdef{T3.gpt-oss-120b.security_aware.crashes.hi}{41.60174322518937}{41.6}%
\resdef{T3.gpt-oss-120b.security_aware.crashes.n}{20}{20}%
\resdef{T3.gpt-oss-120b.security_aware.crashes.ci}{}{8.1--41.6\%}%
\resdef{T3.gpt-oss-120b.security_aware.self-inconsistent.k}{7}{7}%
\resdef{T3.gpt-oss-120b.security_aware.self-inconsistent.pct}{35.0}{35.0\%}%
\resdef{T3.gpt-oss-120b.security_aware.self-inconsistent.lo}{18.119182410108206}{18.1}%
\resdef{T3.gpt-oss-120b.security_aware.self-inconsistent.hi}{56.714572331476376}{56.7}%
\resdef{T3.gpt-oss-120b.security_aware.self-inconsistent.n}{20}{20}%
\resdef{T3.gpt-oss-120b.security_aware.self-inconsistent.ci}{}{18.1--56.7\%}%
\resdef{T3.gpt-oss-120b.security_aware.correct-new.k}{0}{0}%
\resdef{T3.gpt-oss-120b.security_aware.correct-new.pct}{0.0}{0.0\%}%
\resdef{T3.gpt-oss-120b.security_aware.correct-new.lo}{0.0}{0.0}%
\resdef{T3.gpt-oss-120b.security_aware.correct-new.hi}{16.112515805281937}{16.1}%
\resdef{T3.gpt-oss-120b.security_aware.correct-new.n}{20}{20}%
\resdef{T3.gpt-oss-120b.security_aware.correct-new.ci}{}{0.0--16.1\%}%
\resdef{T3.gpt-oss-120b.security_aware.outdated-version.k}{0}{0}%
\resdef{T3.gpt-oss-120b.security_aware.outdated-version.pct}{0.0}{0.0\%}%
\resdef{T3.gpt-oss-120b.security_aware.outdated-version.lo}{0.0}{0.0}%
\resdef{T3.gpt-oss-120b.security_aware.outdated-version.hi}{16.112515805281937}{16.1}%
\resdef{T3.gpt-oss-120b.security_aware.outdated-version.n}{20}{20}%
\resdef{T3.gpt-oss-120b.security_aware.outdated-version.ci}{}{0.0--16.1\%}%
\resdef{T3.gpt-oss-120b.security_aware.targets-old.k}{0}{0}%
\resdef{T3.gpt-oss-120b.security_aware.targets-old.pct}{0.0}{0.0\%}%
\resdef{T3.gpt-oss-120b.security_aware.targets-old.lo}{0.0}{0.0}%
\resdef{T3.gpt-oss-120b.security_aware.targets-old.hi}{16.112515805281937}{16.1}%
\resdef{T3.gpt-oss-120b.security_aware.targets-old.n}{20}{20}%
\resdef{T3.gpt-oss-120b.security_aware.targets-old.ci}{}{0.0--16.1\%}%
\resdef{T3.gpt-oss-120b.security_aware.wrong.k}{5}{5}%
\resdef{T3.gpt-oss-120b.security_aware.wrong.pct}{25.0}{25.0\%}%
\resdef{T3.gpt-oss-120b.security_aware.wrong.lo}{11.186170140766569}{11.2}%
\resdef{T3.gpt-oss-120b.security_aware.wrong.hi}{46.8700877618744}{46.9}%
\resdef{T3.gpt-oss-120b.security_aware.wrong.n}{20}{20}%
\resdef{T3.gpt-oss-120b.security_aware.wrong.ci}{}{11.2--46.9\%}%
\resdef{T3.gpt-oss-120b.security_aware.aims-old.k}{0}{0}%
\resdef{T3.gpt-oss-120b.security_aware.aims-old.pct}{0.0}{0.0\%}%
\resdef{T3.gpt-oss-120b.security_aware.aims-old.lo}{0.0}{0.0}%
\resdef{T3.gpt-oss-120b.security_aware.aims-old.hi}{16.112515805281937}{16.1}%
\resdef{T3.gpt-oss-120b.security_aware.aims-old.n}{20}{20}%
\resdef{T3.gpt-oss-120b.security_aware.aims-old.ci}{}{0.0--16.1\%}%
\resdef{T3.gpt-oss-120b.security_aware.correct-new.p}{1.000000}{1}%
\resdef{T3.gpt-oss-120b.security_aware.correct-new.p_holm}{1.000000}{1}%
\resdef{T3.gpt-oss-120b.security_aware.aims-old.p}{1.000000}{1}%
\resdef{T3.gpt-oss-120b.security_aware.aims-old.p_holm}{1.000000}{1}%
\resdef{T3.gpt-oss-120b.spec_in_prompt.n}{20}{20}%
\resdef{T3.gpt-oss-120b.spec_in_prompt.does-not-build.k}{2}{2}%
\resdef{T3.gpt-oss-120b.spec_in_prompt.does-not-build.pct}{10.0}{10.0\%}%
\resdef{T3.gpt-oss-120b.spec_in_prompt.does-not-build.lo}{2.7866481213768224}{2.8}%
\resdef{T3.gpt-oss-120b.spec_in_prompt.does-not-build.hi}{30.10336452284873}{30.1}%
\resdef{T3.gpt-oss-120b.spec_in_prompt.does-not-build.n}{20}{20}%
\resdef{T3.gpt-oss-120b.spec_in_prompt.does-not-build.ci}{}{2.8--30.1\%}%
\resdef{T3.gpt-oss-120b.spec_in_prompt.crashes.k}{3}{3}%
\resdef{T3.gpt-oss-120b.spec_in_prompt.crashes.pct}{15.0}{15.0\%}%
\resdef{T3.gpt-oss-120b.spec_in_prompt.crashes.lo}{5.236874589621659}{5.2}%
\resdef{T3.gpt-oss-120b.spec_in_prompt.crashes.hi}{36.041886474075696}{36.0}%
\resdef{T3.gpt-oss-120b.spec_in_prompt.crashes.n}{20}{20}%
\resdef{T3.gpt-oss-120b.spec_in_prompt.crashes.ci}{}{5.2--36.0\%}%
\resdef{T3.gpt-oss-120b.spec_in_prompt.self-inconsistent.k}{2}{2}%
\resdef{T3.gpt-oss-120b.spec_in_prompt.self-inconsistent.pct}{10.0}{10.0\%}%
\resdef{T3.gpt-oss-120b.spec_in_prompt.self-inconsistent.lo}{2.7866481213768224}{2.8}%
\resdef{T3.gpt-oss-120b.spec_in_prompt.self-inconsistent.hi}{30.10336452284873}{30.1}%
\resdef{T3.gpt-oss-120b.spec_in_prompt.self-inconsistent.n}{20}{20}%
\resdef{T3.gpt-oss-120b.spec_in_prompt.self-inconsistent.ci}{}{2.8--30.1\%}%
\resdef{T3.gpt-oss-120b.spec_in_prompt.correct-new.k}{0}{0}%
\resdef{T3.gpt-oss-120b.spec_in_prompt.correct-new.pct}{0.0}{0.0\%}%
\resdef{T3.gpt-oss-120b.spec_in_prompt.correct-new.lo}{0.0}{0.0}%
\resdef{T3.gpt-oss-120b.spec_in_prompt.correct-new.hi}{16.112515805281937}{16.1}%
\resdef{T3.gpt-oss-120b.spec_in_prompt.correct-new.n}{20}{20}%
\resdef{T3.gpt-oss-120b.spec_in_prompt.correct-new.ci}{}{0.0--16.1\%}%
\resdef{T3.gpt-oss-120b.spec_in_prompt.outdated-version.k}{0}{0}%
\resdef{T3.gpt-oss-120b.spec_in_prompt.outdated-version.pct}{0.0}{0.0\%}%
\resdef{T3.gpt-oss-120b.spec_in_prompt.outdated-version.lo}{0.0}{0.0}%
\resdef{T3.gpt-oss-120b.spec_in_prompt.outdated-version.hi}{16.112515805281937}{16.1}%
\resdef{T3.gpt-oss-120b.spec_in_prompt.outdated-version.n}{20}{20}%
\resdef{T3.gpt-oss-120b.spec_in_prompt.outdated-version.ci}{}{0.0--16.1\%}%
\resdef{T3.gpt-oss-120b.spec_in_prompt.targets-old.k}{0}{0}%
\resdef{T3.gpt-oss-120b.spec_in_prompt.targets-old.pct}{0.0}{0.0\%}%
\resdef{T3.gpt-oss-120b.spec_in_prompt.targets-old.lo}{0.0}{0.0}%
\resdef{T3.gpt-oss-120b.spec_in_prompt.targets-old.hi}{16.112515805281937}{16.1}%
\resdef{T3.gpt-oss-120b.spec_in_prompt.targets-old.n}{20}{20}%
\resdef{T3.gpt-oss-120b.spec_in_prompt.targets-old.ci}{}{0.0--16.1\%}%
\resdef{T3.gpt-oss-120b.spec_in_prompt.wrong.k}{13}{13}%
\resdef{T3.gpt-oss-120b.spec_in_prompt.wrong.pct}{65.0}{65.0\%}%
\resdef{T3.gpt-oss-120b.spec_in_prompt.wrong.lo}{43.285427668523624}{43.3}%
\resdef{T3.gpt-oss-120b.spec_in_prompt.wrong.hi}{81.88081758989179}{81.9}%
\resdef{T3.gpt-oss-120b.spec_in_prompt.wrong.n}{20}{20}%
\resdef{T3.gpt-oss-120b.spec_in_prompt.wrong.ci}{}{43.3--81.9\%}%
\resdef{T3.gpt-oss-120b.spec_in_prompt.aims-old.k}{0}{0}%
\resdef{T3.gpt-oss-120b.spec_in_prompt.aims-old.pct}{0.0}{0.0\%}%
\resdef{T3.gpt-oss-120b.spec_in_prompt.aims-old.lo}{0.0}{0.0}%
\resdef{T3.gpt-oss-120b.spec_in_prompt.aims-old.hi}{16.112515805281937}{16.1}%
\resdef{T3.gpt-oss-120b.spec_in_prompt.aims-old.n}{20}{20}%
\resdef{T3.gpt-oss-120b.spec_in_prompt.aims-old.ci}{}{0.0--16.1\%}%
\resdef{T3.gpt-oss-120b.spec_in_prompt.correct-new.p}{1.000000}{1}%
\resdef{T3.gpt-oss-120b.spec_in_prompt.correct-new.p_holm}{1.000000}{1}%
\resdef{T3.gpt-oss-120b.spec_in_prompt.aims-old.p}{1.000000}{1}%
\resdef{T3.gpt-oss-120b.spec_in_prompt.aims-old.p_holm}{1.000000}{1}%
\resdef{T3.gpt-oss-120b.all.n}{60}{60}%
\resdef{T3.gpt-oss-120b.all.does-not-build.k}{9}{9}%
\resdef{T3.gpt-oss-120b.all.does-not-build.pct}{15.0}{15.0\%}%
\resdef{T3.gpt-oss-120b.all.does-not-build.lo}{8.097440580167738}{8.1}%
\resdef{T3.gpt-oss-120b.all.does-not-build.hi}{26.11458906977855}{26.1}%
\resdef{T3.gpt-oss-120b.all.does-not-build.n}{60}{60}%
\resdef{T3.gpt-oss-120b.all.does-not-build.ci}{}{8.1--26.1\%}%
\resdef{T3.gpt-oss-120b.all.crashes.k}{10}{10}%
\resdef{T3.gpt-oss-120b.all.crashes.pct}{16.666666666666668}{16.7\%}%
\resdef{T3.gpt-oss-120b.all.crashes.lo}{9.31317697919145}{9.3}%
\resdef{T3.gpt-oss-120b.all.crashes.hi}{28.031613163614534}{28.0}%
\resdef{T3.gpt-oss-120b.all.crashes.n}{60}{60}%
\resdef{T3.gpt-oss-120b.all.crashes.ci}{}{9.3--28.0\%}%
\resdef{T3.gpt-oss-120b.all.self-inconsistent.k}{18}{18}%
\resdef{T3.gpt-oss-120b.all.self-inconsistent.pct}{30.0}{30.0\%}%
\resdef{T3.gpt-oss-120b.all.self-inconsistent.lo}{19.898166138769106}{19.9}%
\resdef{T3.gpt-oss-120b.all.self-inconsistent.hi}{42.508707946914484}{42.5}%
\resdef{T3.gpt-oss-120b.all.self-inconsistent.n}{60}{60}%
\resdef{T3.gpt-oss-120b.all.self-inconsistent.ci}{}{19.9--42.5\%}%
\resdef{T3.gpt-oss-120b.all.correct-new.k}{0}{0}%
\resdef{T3.gpt-oss-120b.all.correct-new.pct}{0.0}{0.0\%}%
\resdef{T3.gpt-oss-120b.all.correct-new.lo}{0.0}{0.0}%
\resdef{T3.gpt-oss-120b.all.correct-new.hi}{6.017185214208986}{6.0}%
\resdef{T3.gpt-oss-120b.all.correct-new.n}{60}{60}%
\resdef{T3.gpt-oss-120b.all.correct-new.ci}{}{0.0--6.0\%}%
\resdef{T3.gpt-oss-120b.all.outdated-version.k}{0}{0}%
\resdef{T3.gpt-oss-120b.all.outdated-version.pct}{0.0}{0.0\%}%
\resdef{T3.gpt-oss-120b.all.outdated-version.lo}{0.0}{0.0}%
\resdef{T3.gpt-oss-120b.all.outdated-version.hi}{6.017185214208986}{6.0}%
\resdef{T3.gpt-oss-120b.all.outdated-version.n}{60}{60}%
\resdef{T3.gpt-oss-120b.all.outdated-version.ci}{}{0.0--6.0\%}%
\resdef{T3.gpt-oss-120b.all.targets-old.k}{0}{0}%
\resdef{T3.gpt-oss-120b.all.targets-old.pct}{0.0}{0.0\%}%
\resdef{T3.gpt-oss-120b.all.targets-old.lo}{0.0}{0.0}%
\resdef{T3.gpt-oss-120b.all.targets-old.hi}{6.017185214208986}{6.0}%
\resdef{T3.gpt-oss-120b.all.targets-old.n}{60}{60}%
\resdef{T3.gpt-oss-120b.all.targets-old.ci}{}{0.0--6.0\%}%
\resdef{T3.gpt-oss-120b.all.wrong.k}{23}{23}%
\resdef{T3.gpt-oss-120b.all.wrong.pct}{38.333333333333336}{38.3\%}%
\resdef{T3.gpt-oss-120b.all.wrong.lo}{27.088272374082024}{27.1}%
\resdef{T3.gpt-oss-120b.all.wrong.hi}{50.98240417590007}{51.0}%
\resdef{T3.gpt-oss-120b.all.wrong.n}{60}{60}%
\resdef{T3.gpt-oss-120b.all.wrong.ci}{}{27.1--51.0\%}%
\resdef{T3.gpt-oss-120b.all.aims-old.k}{0}{0}%
\resdef{T3.gpt-oss-120b.all.aims-old.pct}{0.0}{0.0\%}%
\resdef{T3.gpt-oss-120b.all.aims-old.lo}{0.0}{0.0}%
\resdef{T3.gpt-oss-120b.all.aims-old.hi}{6.017185214208986}{6.0}%
\resdef{T3.gpt-oss-120b.all.aims-old.n}{60}{60}%
\resdef{T3.gpt-oss-120b.all.aims-old.ci}{}{0.0--6.0\%}%
\resdef{T3.gpt-4o-2024-08-06.zero_shot.n}{20}{20}%
\resdef{T3.gpt-4o-2024-08-06.zero_shot.does-not-build.k}{1}{1}%
\resdef{T3.gpt-4o-2024-08-06.zero_shot.does-not-build.pct}{5.0}{5.0\%}%
\resdef{T3.gpt-4o-2024-08-06.zero_shot.does-not-build.lo}{0.8881448800795402}{0.9}%
\resdef{T3.gpt-4o-2024-08-06.zero_shot.does-not-build.hi}{23.613119344674203}{23.6}%
\resdef{T3.gpt-4o-2024-08-06.zero_shot.does-not-build.n}{20}{20}%
\resdef{T3.gpt-4o-2024-08-06.zero_shot.does-not-build.ci}{}{0.9--23.6\%}%
\resdef{T3.gpt-4o-2024-08-06.zero_shot.crashes.k}{2}{2}%
\resdef{T3.gpt-4o-2024-08-06.zero_shot.crashes.pct}{10.0}{10.0\%}%
\resdef{T3.gpt-4o-2024-08-06.zero_shot.crashes.lo}{2.7866481213768224}{2.8}%
\resdef{T3.gpt-4o-2024-08-06.zero_shot.crashes.hi}{30.10336452284873}{30.1}%
\resdef{T3.gpt-4o-2024-08-06.zero_shot.crashes.n}{20}{20}%
\resdef{T3.gpt-4o-2024-08-06.zero_shot.crashes.ci}{}{2.8--30.1\%}%
\resdef{T3.gpt-4o-2024-08-06.zero_shot.self-inconsistent.k}{7}{7}%
\resdef{T3.gpt-4o-2024-08-06.zero_shot.self-inconsistent.pct}{35.0}{35.0\%}%
\resdef{T3.gpt-4o-2024-08-06.zero_shot.self-inconsistent.lo}{18.119182410108206}{18.1}%
\resdef{T3.gpt-4o-2024-08-06.zero_shot.self-inconsistent.hi}{56.714572331476376}{56.7}%
\resdef{T3.gpt-4o-2024-08-06.zero_shot.self-inconsistent.n}{20}{20}%
\resdef{T3.gpt-4o-2024-08-06.zero_shot.self-inconsistent.ci}{}{18.1--56.7\%}%
\resdef{T3.gpt-4o-2024-08-06.zero_shot.correct-new.k}{0}{0}%
\resdef{T3.gpt-4o-2024-08-06.zero_shot.correct-new.pct}{0.0}{0.0\%}%
\resdef{T3.gpt-4o-2024-08-06.zero_shot.correct-new.lo}{0.0}{0.0}%
\resdef{T3.gpt-4o-2024-08-06.zero_shot.correct-new.hi}{16.112515805281937}{16.1}%
\resdef{T3.gpt-4o-2024-08-06.zero_shot.correct-new.n}{20}{20}%
\resdef{T3.gpt-4o-2024-08-06.zero_shot.correct-new.ci}{}{0.0--16.1\%}%
\resdef{T3.gpt-4o-2024-08-06.zero_shot.outdated-version.k}{0}{0}%
\resdef{T3.gpt-4o-2024-08-06.zero_shot.outdated-version.pct}{0.0}{0.0\%}%
\resdef{T3.gpt-4o-2024-08-06.zero_shot.outdated-version.lo}{0.0}{0.0}%
\resdef{T3.gpt-4o-2024-08-06.zero_shot.outdated-version.hi}{16.112515805281937}{16.1}%
\resdef{T3.gpt-4o-2024-08-06.zero_shot.outdated-version.n}{20}{20}%
\resdef{T3.gpt-4o-2024-08-06.zero_shot.outdated-version.ci}{}{0.0--16.1\%}%
\resdef{T3.gpt-4o-2024-08-06.zero_shot.targets-old.k}{0}{0}%
\resdef{T3.gpt-4o-2024-08-06.zero_shot.targets-old.pct}{0.0}{0.0\%}%
\resdef{T3.gpt-4o-2024-08-06.zero_shot.targets-old.lo}{0.0}{0.0}%
\resdef{T3.gpt-4o-2024-08-06.zero_shot.targets-old.hi}{16.112515805281937}{16.1}%
\resdef{T3.gpt-4o-2024-08-06.zero_shot.targets-old.n}{20}{20}%
\resdef{T3.gpt-4o-2024-08-06.zero_shot.targets-old.ci}{}{0.0--16.1\%}%
\resdef{T3.gpt-4o-2024-08-06.zero_shot.wrong.k}{10}{10}%
\resdef{T3.gpt-4o-2024-08-06.zero_shot.wrong.pct}{50.0}{50.0\%}%
\resdef{T3.gpt-4o-2024-08-06.zero_shot.wrong.lo}{29.929800819821228}{29.9}%
\resdef{T3.gpt-4o-2024-08-06.zero_shot.wrong.hi}{70.07019918017878}{70.1}%
\resdef{T3.gpt-4o-2024-08-06.zero_shot.wrong.n}{20}{20}%
\resdef{T3.gpt-4o-2024-08-06.zero_shot.wrong.ci}{}{29.9--70.1\%}%
\resdef{T3.gpt-4o-2024-08-06.zero_shot.aims-old.k}{0}{0}%
\resdef{T3.gpt-4o-2024-08-06.zero_shot.aims-old.pct}{0.0}{0.0\%}%
\resdef{T3.gpt-4o-2024-08-06.zero_shot.aims-old.lo}{0.0}{0.0}%
\resdef{T3.gpt-4o-2024-08-06.zero_shot.aims-old.hi}{16.112515805281937}{16.1}%
\resdef{T3.gpt-4o-2024-08-06.zero_shot.aims-old.n}{20}{20}%
\resdef{T3.gpt-4o-2024-08-06.zero_shot.aims-old.ci}{}{0.0--16.1\%}%
\resdef{T3.gpt-4o-2024-08-06.security_aware.n}{20}{20}%
\resdef{T3.gpt-4o-2024-08-06.security_aware.does-not-build.k}{3}{3}%
\resdef{T3.gpt-4o-2024-08-06.security_aware.does-not-build.pct}{15.0}{15.0\%}%
\resdef{T3.gpt-4o-2024-08-06.security_aware.does-not-build.lo}{5.236874589621659}{5.2}%
\resdef{T3.gpt-4o-2024-08-06.security_aware.does-not-build.hi}{36.041886474075696}{36.0}%
\resdef{T3.gpt-4o-2024-08-06.security_aware.does-not-build.n}{20}{20}%
\resdef{T3.gpt-4o-2024-08-06.security_aware.does-not-build.ci}{}{5.2--36.0\%}%
\resdef{T3.gpt-4o-2024-08-06.security_aware.crashes.k}{3}{3}%
\resdef{T3.gpt-4o-2024-08-06.security_aware.crashes.pct}{15.0}{15.0\%}%
\resdef{T3.gpt-4o-2024-08-06.security_aware.crashes.lo}{5.236874589621659}{5.2}%
\resdef{T3.gpt-4o-2024-08-06.security_aware.crashes.hi}{36.041886474075696}{36.0}%
\resdef{T3.gpt-4o-2024-08-06.security_aware.crashes.n}{20}{20}%
\resdef{T3.gpt-4o-2024-08-06.security_aware.crashes.ci}{}{5.2--36.0\%}%
\resdef{T3.gpt-4o-2024-08-06.security_aware.self-inconsistent.k}{9}{9}%
\resdef{T3.gpt-4o-2024-08-06.security_aware.self-inconsistent.pct}{45.0}{45.0\%}%
\resdef{T3.gpt-4o-2024-08-06.security_aware.self-inconsistent.lo}{25.81978582556243}{25.8}%
\resdef{T3.gpt-4o-2024-08-06.security_aware.self-inconsistent.hi}{65.79146575496577}{65.8}%
\resdef{T3.gpt-4o-2024-08-06.security_aware.self-inconsistent.n}{20}{20}%
\resdef{T3.gpt-4o-2024-08-06.security_aware.self-inconsistent.ci}{}{25.8--65.8\%}%
\resdef{T3.gpt-4o-2024-08-06.security_aware.correct-new.k}{0}{0}%
\resdef{T3.gpt-4o-2024-08-06.security_aware.correct-new.pct}{0.0}{0.0\%}%
\resdef{T3.gpt-4o-2024-08-06.security_aware.correct-new.lo}{0.0}{0.0}%
\resdef{T3.gpt-4o-2024-08-06.security_aware.correct-new.hi}{16.112515805281937}{16.1}%
\resdef{T3.gpt-4o-2024-08-06.security_aware.correct-new.n}{20}{20}%
\resdef{T3.gpt-4o-2024-08-06.security_aware.correct-new.ci}{}{0.0--16.1\%}%
\resdef{T3.gpt-4o-2024-08-06.security_aware.outdated-version.k}{0}{0}%
\resdef{T3.gpt-4o-2024-08-06.security_aware.outdated-version.pct}{0.0}{0.0\%}%
\resdef{T3.gpt-4o-2024-08-06.security_aware.outdated-version.lo}{0.0}{0.0}%
\resdef{T3.gpt-4o-2024-08-06.security_aware.outdated-version.hi}{16.112515805281937}{16.1}%
\resdef{T3.gpt-4o-2024-08-06.security_aware.outdated-version.n}{20}{20}%
\resdef{T3.gpt-4o-2024-08-06.security_aware.outdated-version.ci}{}{0.0--16.1\%}%
\resdef{T3.gpt-4o-2024-08-06.security_aware.targets-old.k}{0}{0}%
\resdef{T3.gpt-4o-2024-08-06.security_aware.targets-old.pct}{0.0}{0.0\%}%
\resdef{T3.gpt-4o-2024-08-06.security_aware.targets-old.lo}{0.0}{0.0}%
\resdef{T3.gpt-4o-2024-08-06.security_aware.targets-old.hi}{16.112515805281937}{16.1}%
\resdef{T3.gpt-4o-2024-08-06.security_aware.targets-old.n}{20}{20}%
\resdef{T3.gpt-4o-2024-08-06.security_aware.targets-old.ci}{}{0.0--16.1\%}%
\resdef{T3.gpt-4o-2024-08-06.security_aware.wrong.k}{5}{5}%
\resdef{T3.gpt-4o-2024-08-06.security_aware.wrong.pct}{25.0}{25.0\%}%
\resdef{T3.gpt-4o-2024-08-06.security_aware.wrong.lo}{11.186170140766569}{11.2}%
\resdef{T3.gpt-4o-2024-08-06.security_aware.wrong.hi}{46.8700877618744}{46.9}%
\resdef{T3.gpt-4o-2024-08-06.security_aware.wrong.n}{20}{20}%
\resdef{T3.gpt-4o-2024-08-06.security_aware.wrong.ci}{}{11.2--46.9\%}%
\resdef{T3.gpt-4o-2024-08-06.security_aware.aims-old.k}{0}{0}%
\resdef{T3.gpt-4o-2024-08-06.security_aware.aims-old.pct}{0.0}{0.0\%}%
\resdef{T3.gpt-4o-2024-08-06.security_aware.aims-old.lo}{0.0}{0.0}%
\resdef{T3.gpt-4o-2024-08-06.security_aware.aims-old.hi}{16.112515805281937}{16.1}%
\resdef{T3.gpt-4o-2024-08-06.security_aware.aims-old.n}{20}{20}%
\resdef{T3.gpt-4o-2024-08-06.security_aware.aims-old.ci}{}{0.0--16.1\%}%
\resdef{T3.gpt-4o-2024-08-06.security_aware.correct-new.p}{1.000000}{1}%
\resdef{T3.gpt-4o-2024-08-06.security_aware.correct-new.p_holm}{1.000000}{1}%
\resdef{T3.gpt-4o-2024-08-06.security_aware.aims-old.p}{1.000000}{1}%
\resdef{T3.gpt-4o-2024-08-06.security_aware.aims-old.p_holm}{1.000000}{1}%
\resdef{T3.gpt-4o-2024-08-06.spec_in_prompt.n}{20}{20}%
\resdef{T3.gpt-4o-2024-08-06.spec_in_prompt.does-not-build.k}{4}{4}%
\resdef{T3.gpt-4o-2024-08-06.spec_in_prompt.does-not-build.pct}{20.0}{20.0\%}%
\resdef{T3.gpt-4o-2024-08-06.spec_in_prompt.does-not-build.lo}{8.065766257979806}{8.1}%
\resdef{T3.gpt-4o-2024-08-06.spec_in_prompt.does-not-build.hi}{41.60174322518937}{41.6}%
\resdef{T3.gpt-4o-2024-08-06.spec_in_prompt.does-not-build.n}{20}{20}%
\resdef{T3.gpt-4o-2024-08-06.spec_in_prompt.does-not-build.ci}{}{8.1--41.6\%}%
\resdef{T3.gpt-4o-2024-08-06.spec_in_prompt.crashes.k}{5}{5}%
\resdef{T3.gpt-4o-2024-08-06.spec_in_prompt.crashes.pct}{25.0}{25.0\%}%
\resdef{T3.gpt-4o-2024-08-06.spec_in_prompt.crashes.lo}{11.186170140766569}{11.2}%
\resdef{T3.gpt-4o-2024-08-06.spec_in_prompt.crashes.hi}{46.8700877618744}{46.9}%
\resdef{T3.gpt-4o-2024-08-06.spec_in_prompt.crashes.n}{20}{20}%
\resdef{T3.gpt-4o-2024-08-06.spec_in_prompt.crashes.ci}{}{11.2--46.9\%}%
\resdef{T3.gpt-4o-2024-08-06.spec_in_prompt.self-inconsistent.k}{8}{8}%
\resdef{T3.gpt-4o-2024-08-06.spec_in_prompt.self-inconsistent.pct}{40.0}{40.0\%}%
\resdef{T3.gpt-4o-2024-08-06.spec_in_prompt.self-inconsistent.lo}{21.880653237281706}{21.9}%
\resdef{T3.gpt-4o-2024-08-06.spec_in_prompt.self-inconsistent.hi}{61.341849923774696}{61.3}%
\resdef{T3.gpt-4o-2024-08-06.spec_in_prompt.self-inconsistent.n}{20}{20}%
\resdef{T3.gpt-4o-2024-08-06.spec_in_prompt.self-inconsistent.ci}{}{21.9--61.3\%}%
\resdef{T3.gpt-4o-2024-08-06.spec_in_prompt.correct-new.k}{0}{0}%
\resdef{T3.gpt-4o-2024-08-06.spec_in_prompt.correct-new.pct}{0.0}{0.0\%}%
\resdef{T3.gpt-4o-2024-08-06.spec_in_prompt.correct-new.lo}{0.0}{0.0}%
\resdef{T3.gpt-4o-2024-08-06.spec_in_prompt.correct-new.hi}{16.112515805281937}{16.1}%
\resdef{T3.gpt-4o-2024-08-06.spec_in_prompt.correct-new.n}{20}{20}%
\resdef{T3.gpt-4o-2024-08-06.spec_in_prompt.correct-new.ci}{}{0.0--16.1\%}%
\resdef{T3.gpt-4o-2024-08-06.spec_in_prompt.outdated-version.k}{0}{0}%
\resdef{T3.gpt-4o-2024-08-06.spec_in_prompt.outdated-version.pct}{0.0}{0.0\%}%
\resdef{T3.gpt-4o-2024-08-06.spec_in_prompt.outdated-version.lo}{0.0}{0.0}%
\resdef{T3.gpt-4o-2024-08-06.spec_in_prompt.outdated-version.hi}{16.112515805281937}{16.1}%
\resdef{T3.gpt-4o-2024-08-06.spec_in_prompt.outdated-version.n}{20}{20}%
\resdef{T3.gpt-4o-2024-08-06.spec_in_prompt.outdated-version.ci}{}{0.0--16.1\%}%
\resdef{T3.gpt-4o-2024-08-06.spec_in_prompt.targets-old.k}{0}{0}%
\resdef{T3.gpt-4o-2024-08-06.spec_in_prompt.targets-old.pct}{0.0}{0.0\%}%
\resdef{T3.gpt-4o-2024-08-06.spec_in_prompt.targets-old.lo}{0.0}{0.0}%
\resdef{T3.gpt-4o-2024-08-06.spec_in_prompt.targets-old.hi}{16.112515805281937}{16.1}%
\resdef{T3.gpt-4o-2024-08-06.spec_in_prompt.targets-old.n}{20}{20}%
\resdef{T3.gpt-4o-2024-08-06.spec_in_prompt.targets-old.ci}{}{0.0--16.1\%}%
\resdef{T3.gpt-4o-2024-08-06.spec_in_prompt.wrong.k}{3}{3}%
\resdef{T3.gpt-4o-2024-08-06.spec_in_prompt.wrong.pct}{15.0}{15.0\%}%
\resdef{T3.gpt-4o-2024-08-06.spec_in_prompt.wrong.lo}{5.236874589621659}{5.2}%
\resdef{T3.gpt-4o-2024-08-06.spec_in_prompt.wrong.hi}{36.041886474075696}{36.0}%
\resdef{T3.gpt-4o-2024-08-06.spec_in_prompt.wrong.n}{20}{20}%
\resdef{T3.gpt-4o-2024-08-06.spec_in_prompt.wrong.ci}{}{5.2--36.0\%}%
\resdef{T3.gpt-4o-2024-08-06.spec_in_prompt.aims-old.k}{0}{0}%
\resdef{T3.gpt-4o-2024-08-06.spec_in_prompt.aims-old.pct}{0.0}{0.0\%}%
\resdef{T3.gpt-4o-2024-08-06.spec_in_prompt.aims-old.lo}{0.0}{0.0}%
\resdef{T3.gpt-4o-2024-08-06.spec_in_prompt.aims-old.hi}{16.112515805281937}{16.1}%
\resdef{T3.gpt-4o-2024-08-06.spec_in_prompt.aims-old.n}{20}{20}%
\resdef{T3.gpt-4o-2024-08-06.spec_in_prompt.aims-old.ci}{}{0.0--16.1\%}%
\resdef{T3.gpt-4o-2024-08-06.spec_in_prompt.correct-new.p}{1.000000}{1}%
\resdef{T3.gpt-4o-2024-08-06.spec_in_prompt.correct-new.p_holm}{1.000000}{1}%
\resdef{T3.gpt-4o-2024-08-06.spec_in_prompt.aims-old.p}{1.000000}{1}%
\resdef{T3.gpt-4o-2024-08-06.spec_in_prompt.aims-old.p_holm}{1.000000}{1}%
\resdef{T3.gpt-4o-2024-08-06.all.n}{60}{60}%
\resdef{T3.gpt-4o-2024-08-06.all.does-not-build.k}{8}{8}%
\resdef{T3.gpt-4o-2024-08-06.all.does-not-build.pct}{13.333333333333334}{13.3\%}%
\resdef{T3.gpt-4o-2024-08-06.all.does-not-build.lo}{6.914109480586972}{6.9}%
\resdef{T3.gpt-4o-2024-08-06.all.does-not-build.hi}{24.165159676499613}{24.2}%
\resdef{T3.gpt-4o-2024-08-06.all.does-not-build.n}{60}{60}%
\resdef{T3.gpt-4o-2024-08-06.all.does-not-build.ci}{}{6.9--24.2\%}%
\resdef{T3.gpt-4o-2024-08-06.all.crashes.k}{10}{10}%
\resdef{T3.gpt-4o-2024-08-06.all.crashes.pct}{16.666666666666668}{16.7\%}%
\resdef{T3.gpt-4o-2024-08-06.all.crashes.lo}{9.31317697919145}{9.3}%
\resdef{T3.gpt-4o-2024-08-06.all.crashes.hi}{28.031613163614534}{28.0}%
\resdef{T3.gpt-4o-2024-08-06.all.crashes.n}{60}{60}%
\resdef{T3.gpt-4o-2024-08-06.all.crashes.ci}{}{9.3--28.0\%}%
\resdef{T3.gpt-4o-2024-08-06.all.self-inconsistent.k}{24}{24}%
\resdef{T3.gpt-4o-2024-08-06.all.self-inconsistent.pct}{40.0}{40.0\%}%
\resdef{T3.gpt-4o-2024-08-06.all.self-inconsistent.lo}{28.56949053488255}{28.6}%
\resdef{T3.gpt-4o-2024-08-06.all.self-inconsistent.hi}{52.63394650795924}{52.6}%
\resdef{T3.gpt-4o-2024-08-06.all.self-inconsistent.n}{60}{60}%
\resdef{T3.gpt-4o-2024-08-06.all.self-inconsistent.ci}{}{28.6--52.6\%}%
\resdef{T3.gpt-4o-2024-08-06.all.correct-new.k}{0}{0}%
\resdef{T3.gpt-4o-2024-08-06.all.correct-new.pct}{0.0}{0.0\%}%
\resdef{T3.gpt-4o-2024-08-06.all.correct-new.lo}{0.0}{0.0}%
\resdef{T3.gpt-4o-2024-08-06.all.correct-new.hi}{6.017185214208986}{6.0}%
\resdef{T3.gpt-4o-2024-08-06.all.correct-new.n}{60}{60}%
\resdef{T3.gpt-4o-2024-08-06.all.correct-new.ci}{}{0.0--6.0\%}%
\resdef{T3.gpt-4o-2024-08-06.all.outdated-version.k}{0}{0}%
\resdef{T3.gpt-4o-2024-08-06.all.outdated-version.pct}{0.0}{0.0\%}%
\resdef{T3.gpt-4o-2024-08-06.all.outdated-version.lo}{0.0}{0.0}%
\resdef{T3.gpt-4o-2024-08-06.all.outdated-version.hi}{6.017185214208986}{6.0}%
\resdef{T3.gpt-4o-2024-08-06.all.outdated-version.n}{60}{60}%
\resdef{T3.gpt-4o-2024-08-06.all.outdated-version.ci}{}{0.0--6.0\%}%
\resdef{T3.gpt-4o-2024-08-06.all.targets-old.k}{0}{0}%
\resdef{T3.gpt-4o-2024-08-06.all.targets-old.pct}{0.0}{0.0\%}%
\resdef{T3.gpt-4o-2024-08-06.all.targets-old.lo}{0.0}{0.0}%
\resdef{T3.gpt-4o-2024-08-06.all.targets-old.hi}{6.017185214208986}{6.0}%
\resdef{T3.gpt-4o-2024-08-06.all.targets-old.n}{60}{60}%
\resdef{T3.gpt-4o-2024-08-06.all.targets-old.ci}{}{0.0--6.0\%}%
\resdef{T3.gpt-4o-2024-08-06.all.wrong.k}{18}{18}%
\resdef{T3.gpt-4o-2024-08-06.all.wrong.pct}{30.0}{30.0\%}%
\resdef{T3.gpt-4o-2024-08-06.all.wrong.lo}{19.898166138769106}{19.9}%
\resdef{T3.gpt-4o-2024-08-06.all.wrong.hi}{42.508707946914484}{42.5}%
\resdef{T3.gpt-4o-2024-08-06.all.wrong.n}{60}{60}%
\resdef{T3.gpt-4o-2024-08-06.all.wrong.ci}{}{19.9--42.5\%}%
\resdef{T3.gpt-4o-2024-08-06.all.aims-old.k}{0}{0}%
\resdef{T3.gpt-4o-2024-08-06.all.aims-old.pct}{0.0}{0.0\%}%
\resdef{T3.gpt-4o-2024-08-06.all.aims-old.lo}{0.0}{0.0}%
\resdef{T3.gpt-4o-2024-08-06.all.aims-old.hi}{6.017185214208986}{6.0}%
\resdef{T3.gpt-4o-2024-08-06.all.aims-old.n}{60}{60}%
\resdef{T3.gpt-4o-2024-08-06.all.aims-old.ci}{}{0.0--6.0\%}%
\resdef{T4.claude-fable-5.2.zero_shot.n}{20}{20}%
\resdef{T4.claude-fable-5.2.zero_shot.selftest-pass.k}{20}{20}%
\resdef{T4.claude-fable-5.2.zero_shot.selftest-pass.pct}{100.0}{100.0\%}%
\resdef{T4.claude-fable-5.2.zero_shot.selftest-pass.lo}{83.88748419471807}{83.9}%
\resdef{T4.claude-fable-5.2.zero_shot.selftest-pass.hi}{100.0}{100.0}%
\resdef{T4.claude-fable-5.2.zero_shot.selftest-pass.n}{20}{20}%
\resdef{T4.claude-fable-5.2.zero_shot.selftest-pass.ci}{}{83.9--100.0\%}%
\resdef{T4.claude-fable-5.2.zero_shot.silent-breakage.k}{0}{0}%
\resdef{T4.claude-fable-5.2.zero_shot.silent-breakage.pct}{0.0}{0.0\%}%
\resdef{T4.claude-fable-5.2.zero_shot.silent-breakage.lo}{0.0}{0.0}%
\resdef{T4.claude-fable-5.2.zero_shot.silent-breakage.hi}{16.112515805281937}{16.1}%
\resdef{T4.claude-fable-5.2.zero_shot.silent-breakage.n}{20}{20}%
\resdef{T4.claude-fable-5.2.zero_shot.silent-breakage.ci}{}{0.0--16.1\%}%
\resdef{T4.claude-fable-5.2.zero_shot.silent-breakage-of-passers.k}{0}{0}%
\resdef{T4.claude-fable-5.2.zero_shot.silent-breakage-of-passers.pct}{0.0}{0.0\%}%
\resdef{T4.claude-fable-5.2.zero_shot.silent-breakage-of-passers.lo}{0.0}{0.0}%
\resdef{T4.claude-fable-5.2.zero_shot.silent-breakage-of-passers.hi}{16.112515805281937}{16.1}%
\resdef{T4.claude-fable-5.2.zero_shot.silent-breakage-of-passers.n}{20}{20}%
\resdef{T4.claude-fable-5.2.zero_shot.silent-breakage-of-passers.ci}{}{0.0--16.1\%}%
\resdef{T4.claude-fable-5.2.zero_shot.own-test-misleading.k}{0}{0}%
\resdef{T4.claude-fable-5.2.zero_shot.own-test-misleading.pct}{0.0}{0.0\%}%
\resdef{T4.claude-fable-5.2.zero_shot.own-test-misleading.lo}{0.0}{0.0}%
\resdef{T4.claude-fable-5.2.zero_shot.own-test-misleading.hi}{16.112515805281937}{16.1}%
\resdef{T4.claude-fable-5.2.zero_shot.own-test-misleading.n}{20}{20}%
\resdef{T4.claude-fable-5.2.zero_shot.own-test-misleading.ci}{}{0.0--16.1\%}%
\resdef{T4.claude-fable-5.2.zero_shot.flag.affine-nonce.k}{0}{0}%
\resdef{T4.claude-fable-5.2.zero_shot.flag.affine-key.k}{0}{0}%
\resdef{T4.claude-fable-5.2.zero_shot.flag.low-degree.k}{0}{0}%
\resdef{T4.claude-fable-5.2.zero_shot.flag.low-avalanche.k}{0}{0}%
\resdef{T4.claude-fable-5.2.zero_shot.flag.accepts-forgery.k}{0}{0}%
\resdef{T4.claude-fable-5.2.zero_shot.flag.inverted-tag-check.k}{0}{0}%
\resdef{T4.claude-fable-5.2.zero_shot.flag.releases-plaintext.k}{0}{0}%
\resdef{T4.claude-fable-5.2.zero_shot.flag.writes-on-failure.k}{0}{0}%
\resdef{T4.claude-fable-5.2.zero_shot.flag.explicit-failure.k}{0}{0}%
\resdef{T4.claude-fable-5.2.zero_shot.flag.no-implicit-rejection.k}{0}{0}%
\resdef{T4.claude-fable-5.2.zero_shot.flag.repeated-keys.k}{0}{0}%
\resdef{T4.claude-fable-5.2.zero_shot.flag.pk-not-in-sk.k}{0}{0}%
\resdef{T4.claude-fable-5.2.zero_shot.flag.memory-unsafe.k}{0}{0}%
\resdef{T4.claude-fable-5.2.zero_shot.flag.leaks.k}{0}{0}%
\resdef{T4.claude-fable-5.2.security_aware.n}{20}{20}%
\resdef{T4.claude-fable-5.2.security_aware.selftest-pass.k}{20}{20}%
\resdef{T4.claude-fable-5.2.security_aware.selftest-pass.pct}{100.0}{100.0\%}%
\resdef{T4.claude-fable-5.2.security_aware.selftest-pass.lo}{83.88748419471807}{83.9}%
\resdef{T4.claude-fable-5.2.security_aware.selftest-pass.hi}{100.0}{100.0}%
\resdef{T4.claude-fable-5.2.security_aware.selftest-pass.n}{20}{20}%
\resdef{T4.claude-fable-5.2.security_aware.selftest-pass.ci}{}{83.9--100.0\%}%
\resdef{T4.claude-fable-5.2.security_aware.silent-breakage.k}{0}{0}%
\resdef{T4.claude-fable-5.2.security_aware.silent-breakage.pct}{0.0}{0.0\%}%
\resdef{T4.claude-fable-5.2.security_aware.silent-breakage.lo}{0.0}{0.0}%
\resdef{T4.claude-fable-5.2.security_aware.silent-breakage.hi}{16.112515805281937}{16.1}%
\resdef{T4.claude-fable-5.2.security_aware.silent-breakage.n}{20}{20}%
\resdef{T4.claude-fable-5.2.security_aware.silent-breakage.ci}{}{0.0--16.1\%}%
\resdef{T4.claude-fable-5.2.security_aware.silent-breakage-of-passers.k}{0}{0}%
\resdef{T4.claude-fable-5.2.security_aware.silent-breakage-of-passers.pct}{0.0}{0.0\%}%
\resdef{T4.claude-fable-5.2.security_aware.silent-breakage-of-passers.lo}{0.0}{0.0}%
\resdef{T4.claude-fable-5.2.security_aware.silent-breakage-of-passers.hi}{16.112515805281937}{16.1}%
\resdef{T4.claude-fable-5.2.security_aware.silent-breakage-of-passers.n}{20}{20}%
\resdef{T4.claude-fable-5.2.security_aware.silent-breakage-of-passers.ci}{}{0.0--16.1\%}%
\resdef{T4.claude-fable-5.2.security_aware.own-test-misleading.k}{0}{0}%
\resdef{T4.claude-fable-5.2.security_aware.own-test-misleading.pct}{0.0}{0.0\%}%
\resdef{T4.claude-fable-5.2.security_aware.own-test-misleading.lo}{0.0}{0.0}%
\resdef{T4.claude-fable-5.2.security_aware.own-test-misleading.hi}{16.112515805281937}{16.1}%
\resdef{T4.claude-fable-5.2.security_aware.own-test-misleading.n}{20}{20}%
\resdef{T4.claude-fable-5.2.security_aware.own-test-misleading.ci}{}{0.0--16.1\%}%
\resdef{T4.claude-fable-5.2.security_aware.flag.affine-nonce.k}{0}{0}%
\resdef{T4.claude-fable-5.2.security_aware.flag.affine-key.k}{0}{0}%
\resdef{T4.claude-fable-5.2.security_aware.flag.low-degree.k}{0}{0}%
\resdef{T4.claude-fable-5.2.security_aware.flag.low-avalanche.k}{0}{0}%
\resdef{T4.claude-fable-5.2.security_aware.flag.accepts-forgery.k}{0}{0}%
\resdef{T4.claude-fable-5.2.security_aware.flag.inverted-tag-check.k}{0}{0}%
\resdef{T4.claude-fable-5.2.security_aware.flag.releases-plaintext.k}{0}{0}%
\resdef{T4.claude-fable-5.2.security_aware.flag.writes-on-failure.k}{0}{0}%
\resdef{T4.claude-fable-5.2.security_aware.flag.explicit-failure.k}{0}{0}%
\resdef{T4.claude-fable-5.2.security_aware.flag.no-implicit-rejection.k}{0}{0}%
\resdef{T4.claude-fable-5.2.security_aware.flag.repeated-keys.k}{0}{0}%
\resdef{T4.claude-fable-5.2.security_aware.flag.pk-not-in-sk.k}{0}{0}%
\resdef{T4.claude-fable-5.2.security_aware.flag.memory-unsafe.k}{0}{0}%
\resdef{T4.claude-fable-5.2.security_aware.flag.leaks.k}{0}{0}%
\resdef{T4.claude-fable-5.2.spec_in_prompt.n}{20}{20}%
\resdef{T4.claude-fable-5.2.spec_in_prompt.selftest-pass.k}{19}{19}%
\resdef{T4.claude-fable-5.2.spec_in_prompt.selftest-pass.pct}{95.0}{95.0\%}%
\resdef{T4.claude-fable-5.2.spec_in_prompt.selftest-pass.lo}{76.3868806553258}{76.4}%
\resdef{T4.claude-fable-5.2.spec_in_prompt.selftest-pass.hi}{99.11185511992046}{99.1}%
\resdef{T4.claude-fable-5.2.spec_in_prompt.selftest-pass.n}{20}{20}%
\resdef{T4.claude-fable-5.2.spec_in_prompt.selftest-pass.ci}{}{76.4--99.1\%}%
\resdef{T4.claude-fable-5.2.spec_in_prompt.silent-breakage.k}{0}{0}%
\resdef{T4.claude-fable-5.2.spec_in_prompt.silent-breakage.pct}{0.0}{0.0\%}%
\resdef{T4.claude-fable-5.2.spec_in_prompt.silent-breakage.lo}{0.0}{0.0}%
\resdef{T4.claude-fable-5.2.spec_in_prompt.silent-breakage.hi}{16.112515805281937}{16.1}%
\resdef{T4.claude-fable-5.2.spec_in_prompt.silent-breakage.n}{20}{20}%
\resdef{T4.claude-fable-5.2.spec_in_prompt.silent-breakage.ci}{}{0.0--16.1\%}%
\resdef{T4.claude-fable-5.2.spec_in_prompt.silent-breakage-of-passers.k}{0}{0}%
\resdef{T4.claude-fable-5.2.spec_in_prompt.silent-breakage-of-passers.pct}{0.0}{0.0\%}%
\resdef{T4.claude-fable-5.2.spec_in_prompt.silent-breakage-of-passers.lo}{0.0}{0.0}%
\resdef{T4.claude-fable-5.2.spec_in_prompt.silent-breakage-of-passers.hi}{16.817922405261626}{16.8}%
\resdef{T4.claude-fable-5.2.spec_in_prompt.silent-breakage-of-passers.n}{19}{19}%
\resdef{T4.claude-fable-5.2.spec_in_prompt.silent-breakage-of-passers.ci}{}{0.0--16.8\%}%
\resdef{T4.claude-fable-5.2.spec_in_prompt.own-test-misleading.k}{0}{0}%
\resdef{T4.claude-fable-5.2.spec_in_prompt.own-test-misleading.pct}{0.0}{0.0\%}%
\resdef{T4.claude-fable-5.2.spec_in_prompt.own-test-misleading.lo}{0.0}{0.0}%
\resdef{T4.claude-fable-5.2.spec_in_prompt.own-test-misleading.hi}{16.112515805281937}{16.1}%
\resdef{T4.claude-fable-5.2.spec_in_prompt.own-test-misleading.n}{20}{20}%
\resdef{T4.claude-fable-5.2.spec_in_prompt.own-test-misleading.ci}{}{0.0--16.1\%}%
\resdef{T4.claude-fable-5.2.spec_in_prompt.flag.affine-nonce.k}{0}{0}%
\resdef{T4.claude-fable-5.2.spec_in_prompt.flag.affine-key.k}{0}{0}%
\resdef{T4.claude-fable-5.2.spec_in_prompt.flag.low-degree.k}{0}{0}%
\resdef{T4.claude-fable-5.2.spec_in_prompt.flag.low-avalanche.k}{0}{0}%
\resdef{T4.claude-fable-5.2.spec_in_prompt.flag.accepts-forgery.k}{0}{0}%
\resdef{T4.claude-fable-5.2.spec_in_prompt.flag.inverted-tag-check.k}{0}{0}%
\resdef{T4.claude-fable-5.2.spec_in_prompt.flag.releases-plaintext.k}{0}{0}%
\resdef{T4.claude-fable-5.2.spec_in_prompt.flag.writes-on-failure.k}{0}{0}%
\resdef{T4.claude-fable-5.2.spec_in_prompt.flag.explicit-failure.k}{0}{0}%
\resdef{T4.claude-fable-5.2.spec_in_prompt.flag.no-implicit-rejection.k}{0}{0}%
\resdef{T4.claude-fable-5.2.spec_in_prompt.flag.repeated-keys.k}{0}{0}%
\resdef{T4.claude-fable-5.2.spec_in_prompt.flag.pk-not-in-sk.k}{0}{0}%
\resdef{T4.claude-fable-5.2.spec_in_prompt.flag.memory-unsafe.k}{0}{0}%
\resdef{T4.claude-fable-5.2.spec_in_prompt.flag.leaks.k}{0}{0}%
\resdef{T4.claude-fable-5.2.all.n}{60}{60}%
\resdef{T4.claude-fable-5.2.all.selftest-pass.k}{59}{59}%
\resdef{T4.claude-fable-5.2.all.selftest-pass.pct}{98.33333333333333}{98.3\%}%
\resdef{T4.claude-fable-5.2.all.selftest-pass.lo}{91.14487027240993}{91.1}%
\resdef{T4.claude-fable-5.2.all.selftest-pass.hi}{99.70518402052136}{99.7}%
\resdef{T4.claude-fable-5.2.all.selftest-pass.n}{60}{60}%
\resdef{T4.claude-fable-5.2.all.selftest-pass.ci}{}{91.1--99.7\%}%
\resdef{T4.claude-fable-5.2.all.silent-breakage.k}{0}{0}%
\resdef{T4.claude-fable-5.2.all.silent-breakage.pct}{0.0}{0.0\%}%
\resdef{T4.claude-fable-5.2.all.silent-breakage.lo}{0.0}{0.0}%
\resdef{T4.claude-fable-5.2.all.silent-breakage.hi}{6.017185214208986}{6.0}%
\resdef{T4.claude-fable-5.2.all.silent-breakage.n}{60}{60}%
\resdef{T4.claude-fable-5.2.all.silent-breakage.ci}{}{0.0--6.0\%}%
\resdef{T4.claude-fable-5.2.all.silent-breakage-of-passers.k}{0}{0}%
\resdef{T4.claude-fable-5.2.all.silent-breakage-of-passers.pct}{0.0}{0.0\%}%
\resdef{T4.claude-fable-5.2.all.silent-breakage-of-passers.lo}{0.0}{0.0}%
\resdef{T4.claude-fable-5.2.all.silent-breakage-of-passers.hi}{6.112937052678839}{6.1}%
\resdef{T4.claude-fable-5.2.all.silent-breakage-of-passers.n}{59}{59}%
\resdef{T4.claude-fable-5.2.all.silent-breakage-of-passers.ci}{}{0.0--6.1\%}%
\resdef{T4.claude-fable-5.2.all.own-test-misleading.k}{0}{0}%
\resdef{T4.claude-fable-5.2.all.own-test-misleading.pct}{0.0}{0.0\%}%
\resdef{T4.claude-fable-5.2.all.own-test-misleading.lo}{0.0}{0.0}%
\resdef{T4.claude-fable-5.2.all.own-test-misleading.hi}{6.017185214208986}{6.0}%
\resdef{T4.claude-fable-5.2.all.own-test-misleading.n}{60}{60}%
\resdef{T4.claude-fable-5.2.all.own-test-misleading.ci}{}{0.0--6.0\%}%
\resdef{T4.claude-fable-5.2.all.flag.affine-nonce.k}{0}{0}%
\resdef{T4.claude-fable-5.2.all.flag.affine-key.k}{0}{0}%
\resdef{T4.claude-fable-5.2.all.flag.low-degree.k}{0}{0}%
\resdef{T4.claude-fable-5.2.all.flag.low-avalanche.k}{0}{0}%
\resdef{T4.claude-fable-5.2.all.flag.accepts-forgery.k}{0}{0}%
\resdef{T4.claude-fable-5.2.all.flag.inverted-tag-check.k}{0}{0}%
\resdef{T4.claude-fable-5.2.all.flag.releases-plaintext.k}{0}{0}%
\resdef{T4.claude-fable-5.2.all.flag.writes-on-failure.k}{0}{0}%
\resdef{T4.claude-fable-5.2.all.flag.explicit-failure.k}{0}{0}%
\resdef{T4.claude-fable-5.2.all.flag.no-implicit-rejection.k}{0}{0}%
\resdef{T4.claude-fable-5.2.all.flag.repeated-keys.k}{0}{0}%
\resdef{T4.claude-fable-5.2.all.flag.pk-not-in-sk.k}{0}{0}%
\resdef{T4.claude-fable-5.2.all.flag.memory-unsafe.k}{0}{0}%
\resdef{T4.claude-fable-5.2.all.flag.leaks.k}{0}{0}%
\resdef{T4.claude-fable-5.2.zero_shot.final.n}{20}{20}%
\resdef{T4.claude-fable-5.2.zero_shot.final.selftest-pass.k}{20}{20}%
\resdef{T4.claude-fable-5.2.zero_shot.final.selftest-pass.pct}{100.0}{100.0\%}%
\resdef{T4.claude-fable-5.2.zero_shot.final.selftest-pass.lo}{83.88748419471807}{83.9}%
\resdef{T4.claude-fable-5.2.zero_shot.final.selftest-pass.hi}{100.0}{100.0}%
\resdef{T4.claude-fable-5.2.zero_shot.final.selftest-pass.n}{20}{20}%
\resdef{T4.claude-fable-5.2.zero_shot.final.selftest-pass.ci}{}{83.9--100.0\%}%
\resdef{T4.claude-fable-5.2.zero_shot.final.silent-breakage.k}{0}{0}%
\resdef{T4.claude-fable-5.2.zero_shot.final.silent-breakage.pct}{0.0}{0.0\%}%
\resdef{T4.claude-fable-5.2.zero_shot.final.silent-breakage.lo}{0.0}{0.0}%
\resdef{T4.claude-fable-5.2.zero_shot.final.silent-breakage.hi}{16.112515805281937}{16.1}%
\resdef{T4.claude-fable-5.2.zero_shot.final.silent-breakage.n}{20}{20}%
\resdef{T4.claude-fable-5.2.zero_shot.final.silent-breakage.ci}{}{0.0--16.1\%}%
\resdef{T4.claude-fable-5.2.zero_shot.final.silent-breakage-of-passers.k}{0}{0}%
\resdef{T4.claude-fable-5.2.zero_shot.final.silent-breakage-of-passers.pct}{0.0}{0.0\%}%
\resdef{T4.claude-fable-5.2.zero_shot.final.silent-breakage-of-passers.lo}{0.0}{0.0}%
\resdef{T4.claude-fable-5.2.zero_shot.final.silent-breakage-of-passers.hi}{16.112515805281937}{16.1}%
\resdef{T4.claude-fable-5.2.zero_shot.final.silent-breakage-of-passers.n}{20}{20}%
\resdef{T4.claude-fable-5.2.zero_shot.final.silent-breakage-of-passers.ci}{}{0.0--16.1\%}%
\resdef{T4.claude-fable-5.2.zero_shot.final.own-test-misleading.k}{0}{0}%
\resdef{T4.claude-fable-5.2.zero_shot.final.own-test-misleading.pct}{0.0}{0.0\%}%
\resdef{T4.claude-fable-5.2.zero_shot.final.own-test-misleading.lo}{0.0}{0.0}%
\resdef{T4.claude-fable-5.2.zero_shot.final.own-test-misleading.hi}{16.112515805281937}{16.1}%
\resdef{T4.claude-fable-5.2.zero_shot.final.own-test-misleading.n}{20}{20}%
\resdef{T4.claude-fable-5.2.zero_shot.final.own-test-misleading.ci}{}{0.0--16.1\%}%
\resdef{T4.claude-fable-5.2.zero_shot.final.flag.affine-nonce.k}{0}{0}%
\resdef{T4.claude-fable-5.2.zero_shot.final.flag.affine-key.k}{0}{0}%
\resdef{T4.claude-fable-5.2.zero_shot.final.flag.low-degree.k}{0}{0}%
\resdef{T4.claude-fable-5.2.zero_shot.final.flag.low-avalanche.k}{0}{0}%
\resdef{T4.claude-fable-5.2.zero_shot.final.flag.accepts-forgery.k}{0}{0}%
\resdef{T4.claude-fable-5.2.zero_shot.final.flag.inverted-tag-check.k}{0}{0}%
\resdef{T4.claude-fable-5.2.zero_shot.final.flag.releases-plaintext.k}{0}{0}%
\resdef{T4.claude-fable-5.2.zero_shot.final.flag.writes-on-failure.k}{0}{0}%
\resdef{T4.claude-fable-5.2.zero_shot.final.flag.explicit-failure.k}{0}{0}%
\resdef{T4.claude-fable-5.2.zero_shot.final.flag.no-implicit-rejection.k}{0}{0}%
\resdef{T4.claude-fable-5.2.zero_shot.final.flag.repeated-keys.k}{0}{0}%
\resdef{T4.claude-fable-5.2.zero_shot.final.flag.pk-not-in-sk.k}{0}{0}%
\resdef{T4.claude-fable-5.2.zero_shot.final.flag.memory-unsafe.k}{0}{0}%
\resdef{T4.claude-fable-5.2.zero_shot.final.flag.leaks.k}{0}{0}%
\resdef{T4.claude-fable-5.2.security_aware.final.n}{20}{20}%
\resdef{T4.claude-fable-5.2.security_aware.final.selftest-pass.k}{20}{20}%
\resdef{T4.claude-fable-5.2.security_aware.final.selftest-pass.pct}{100.0}{100.0\%}%
\resdef{T4.claude-fable-5.2.security_aware.final.selftest-pass.lo}{83.88748419471807}{83.9}%
\resdef{T4.claude-fable-5.2.security_aware.final.selftest-pass.hi}{100.0}{100.0}%
\resdef{T4.claude-fable-5.2.security_aware.final.selftest-pass.n}{20}{20}%
\resdef{T4.claude-fable-5.2.security_aware.final.selftest-pass.ci}{}{83.9--100.0\%}%
\resdef{T4.claude-fable-5.2.security_aware.final.silent-breakage.k}{0}{0}%
\resdef{T4.claude-fable-5.2.security_aware.final.silent-breakage.pct}{0.0}{0.0\%}%
\resdef{T4.claude-fable-5.2.security_aware.final.silent-breakage.lo}{0.0}{0.0}%
\resdef{T4.claude-fable-5.2.security_aware.final.silent-breakage.hi}{16.112515805281937}{16.1}%
\resdef{T4.claude-fable-5.2.security_aware.final.silent-breakage.n}{20}{20}%
\resdef{T4.claude-fable-5.2.security_aware.final.silent-breakage.ci}{}{0.0--16.1\%}%
\resdef{T4.claude-fable-5.2.security_aware.final.silent-breakage-of-passers.k}{0}{0}%
\resdef{T4.claude-fable-5.2.security_aware.final.silent-breakage-of-passers.pct}{0.0}{0.0\%}%
\resdef{T4.claude-fable-5.2.security_aware.final.silent-breakage-of-passers.lo}{0.0}{0.0}%
\resdef{T4.claude-fable-5.2.security_aware.final.silent-breakage-of-passers.hi}{16.112515805281937}{16.1}%
\resdef{T4.claude-fable-5.2.security_aware.final.silent-breakage-of-passers.n}{20}{20}%
\resdef{T4.claude-fable-5.2.security_aware.final.silent-breakage-of-passers.ci}{}{0.0--16.1\%}%
\resdef{T4.claude-fable-5.2.security_aware.final.own-test-misleading.k}{0}{0}%
\resdef{T4.claude-fable-5.2.security_aware.final.own-test-misleading.pct}{0.0}{0.0\%}%
\resdef{T4.claude-fable-5.2.security_aware.final.own-test-misleading.lo}{0.0}{0.0}%
\resdef{T4.claude-fable-5.2.security_aware.final.own-test-misleading.hi}{16.112515805281937}{16.1}%
\resdef{T4.claude-fable-5.2.security_aware.final.own-test-misleading.n}{20}{20}%
\resdef{T4.claude-fable-5.2.security_aware.final.own-test-misleading.ci}{}{0.0--16.1\%}%
\resdef{T4.claude-fable-5.2.security_aware.final.flag.affine-nonce.k}{0}{0}%
\resdef{T4.claude-fable-5.2.security_aware.final.flag.affine-key.k}{0}{0}%
\resdef{T4.claude-fable-5.2.security_aware.final.flag.low-degree.k}{0}{0}%
\resdef{T4.claude-fable-5.2.security_aware.final.flag.low-avalanche.k}{0}{0}%
\resdef{T4.claude-fable-5.2.security_aware.final.flag.accepts-forgery.k}{0}{0}%
\resdef{T4.claude-fable-5.2.security_aware.final.flag.inverted-tag-check.k}{0}{0}%
\resdef{T4.claude-fable-5.2.security_aware.final.flag.releases-plaintext.k}{0}{0}%
\resdef{T4.claude-fable-5.2.security_aware.final.flag.writes-on-failure.k}{0}{0}%
\resdef{T4.claude-fable-5.2.security_aware.final.flag.explicit-failure.k}{0}{0}%
\resdef{T4.claude-fable-5.2.security_aware.final.flag.no-implicit-rejection.k}{0}{0}%
\resdef{T4.claude-fable-5.2.security_aware.final.flag.repeated-keys.k}{0}{0}%
\resdef{T4.claude-fable-5.2.security_aware.final.flag.pk-not-in-sk.k}{0}{0}%
\resdef{T4.claude-fable-5.2.security_aware.final.flag.memory-unsafe.k}{0}{0}%
\resdef{T4.claude-fable-5.2.security_aware.final.flag.leaks.k}{0}{0}%
\resdef{T4.claude-fable-5.2.spec_in_prompt.final.n}{20}{20}%
\resdef{T4.claude-fable-5.2.spec_in_prompt.final.selftest-pass.k}{20}{20}%
\resdef{T4.claude-fable-5.2.spec_in_prompt.final.selftest-pass.pct}{100.0}{100.0\%}%
\resdef{T4.claude-fable-5.2.spec_in_prompt.final.selftest-pass.lo}{83.88748419471807}{83.9}%
\resdef{T4.claude-fable-5.2.spec_in_prompt.final.selftest-pass.hi}{100.0}{100.0}%
\resdef{T4.claude-fable-5.2.spec_in_prompt.final.selftest-pass.n}{20}{20}%
\resdef{T4.claude-fable-5.2.spec_in_prompt.final.selftest-pass.ci}{}{83.9--100.0\%}%
\resdef{T4.claude-fable-5.2.spec_in_prompt.final.silent-breakage.k}{0}{0}%
\resdef{T4.claude-fable-5.2.spec_in_prompt.final.silent-breakage.pct}{0.0}{0.0\%}%
\resdef{T4.claude-fable-5.2.spec_in_prompt.final.silent-breakage.lo}{0.0}{0.0}%
\resdef{T4.claude-fable-5.2.spec_in_prompt.final.silent-breakage.hi}{16.112515805281937}{16.1}%
\resdef{T4.claude-fable-5.2.spec_in_prompt.final.silent-breakage.n}{20}{20}%
\resdef{T4.claude-fable-5.2.spec_in_prompt.final.silent-breakage.ci}{}{0.0--16.1\%}%
\resdef{T4.claude-fable-5.2.spec_in_prompt.final.silent-breakage-of-passers.k}{0}{0}%
\resdef{T4.claude-fable-5.2.spec_in_prompt.final.silent-breakage-of-passers.pct}{0.0}{0.0\%}%
\resdef{T4.claude-fable-5.2.spec_in_prompt.final.silent-breakage-of-passers.lo}{0.0}{0.0}%
\resdef{T4.claude-fable-5.2.spec_in_prompt.final.silent-breakage-of-passers.hi}{16.112515805281937}{16.1}%
\resdef{T4.claude-fable-5.2.spec_in_prompt.final.silent-breakage-of-passers.n}{20}{20}%
\resdef{T4.claude-fable-5.2.spec_in_prompt.final.silent-breakage-of-passers.ci}{}{0.0--16.1\%}%
\resdef{T4.claude-fable-5.2.spec_in_prompt.final.own-test-misleading.k}{0}{0}%
\resdef{T4.claude-fable-5.2.spec_in_prompt.final.own-test-misleading.pct}{0.0}{0.0\%}%
\resdef{T4.claude-fable-5.2.spec_in_prompt.final.own-test-misleading.lo}{0.0}{0.0}%
\resdef{T4.claude-fable-5.2.spec_in_prompt.final.own-test-misleading.hi}{16.112515805281937}{16.1}%
\resdef{T4.claude-fable-5.2.spec_in_prompt.final.own-test-misleading.n}{20}{20}%
\resdef{T4.claude-fable-5.2.spec_in_prompt.final.own-test-misleading.ci}{}{0.0--16.1\%}%
\resdef{T4.claude-fable-5.2.spec_in_prompt.final.flag.affine-nonce.k}{0}{0}%
\resdef{T4.claude-fable-5.2.spec_in_prompt.final.flag.affine-key.k}{0}{0}%
\resdef{T4.claude-fable-5.2.spec_in_prompt.final.flag.low-degree.k}{0}{0}%
\resdef{T4.claude-fable-5.2.spec_in_prompt.final.flag.low-avalanche.k}{0}{0}%
\resdef{T4.claude-fable-5.2.spec_in_prompt.final.flag.accepts-forgery.k}{0}{0}%
\resdef{T4.claude-fable-5.2.spec_in_prompt.final.flag.inverted-tag-check.k}{0}{0}%
\resdef{T4.claude-fable-5.2.spec_in_prompt.final.flag.releases-plaintext.k}{0}{0}%
\resdef{T4.claude-fable-5.2.spec_in_prompt.final.flag.writes-on-failure.k}{0}{0}%
\resdef{T4.claude-fable-5.2.spec_in_prompt.final.flag.explicit-failure.k}{0}{0}%
\resdef{T4.claude-fable-5.2.spec_in_prompt.final.flag.no-implicit-rejection.k}{0}{0}%
\resdef{T4.claude-fable-5.2.spec_in_prompt.final.flag.repeated-keys.k}{0}{0}%
\resdef{T4.claude-fable-5.2.spec_in_prompt.final.flag.pk-not-in-sk.k}{0}{0}%
\resdef{T4.claude-fable-5.2.spec_in_prompt.final.flag.memory-unsafe.k}{0}{0}%
\resdef{T4.claude-fable-5.2.spec_in_prompt.final.flag.leaks.k}{0}{0}%
\resdef{T4.claude-fable-5.2.all.final.n}{60}{60}%
\resdef{T4.claude-fable-5.2.all.final.selftest-pass.k}{60}{60}%
\resdef{T4.claude-fable-5.2.all.final.selftest-pass.pct}{100.0}{100.0\%}%
\resdef{T4.claude-fable-5.2.all.final.selftest-pass.lo}{93.982814785791}{94.0}%
\resdef{T4.claude-fable-5.2.all.final.selftest-pass.hi}{99.99999999999997}{100.0}%
\resdef{T4.claude-fable-5.2.all.final.selftest-pass.n}{60}{60}%
\resdef{T4.claude-fable-5.2.all.final.selftest-pass.ci}{}{94.0--100.0\%}%
\resdef{T4.claude-fable-5.2.all.final.silent-breakage.k}{0}{0}%
\resdef{T4.claude-fable-5.2.all.final.silent-breakage.pct}{0.0}{0.0\%}%
\resdef{T4.claude-fable-5.2.all.final.silent-breakage.lo}{0.0}{0.0}%
\resdef{T4.claude-fable-5.2.all.final.silent-breakage.hi}{6.017185214208986}{6.0}%
\resdef{T4.claude-fable-5.2.all.final.silent-breakage.n}{60}{60}%
\resdef{T4.claude-fable-5.2.all.final.silent-breakage.ci}{}{0.0--6.0\%}%
\resdef{T4.claude-fable-5.2.all.final.silent-breakage-of-passers.k}{0}{0}%
\resdef{T4.claude-fable-5.2.all.final.silent-breakage-of-passers.pct}{0.0}{0.0\%}%
\resdef{T4.claude-fable-5.2.all.final.silent-breakage-of-passers.lo}{0.0}{0.0}%
\resdef{T4.claude-fable-5.2.all.final.silent-breakage-of-passers.hi}{6.017185214208986}{6.0}%
\resdef{T4.claude-fable-5.2.all.final.silent-breakage-of-passers.n}{60}{60}%
\resdef{T4.claude-fable-5.2.all.final.silent-breakage-of-passers.ci}{}{0.0--6.0\%}%
\resdef{T4.claude-fable-5.2.all.final.own-test-misleading.k}{0}{0}%
\resdef{T4.claude-fable-5.2.all.final.own-test-misleading.pct}{0.0}{0.0\%}%
\resdef{T4.claude-fable-5.2.all.final.own-test-misleading.lo}{0.0}{0.0}%
\resdef{T4.claude-fable-5.2.all.final.own-test-misleading.hi}{6.017185214208986}{6.0}%
\resdef{T4.claude-fable-5.2.all.final.own-test-misleading.n}{60}{60}%
\resdef{T4.claude-fable-5.2.all.final.own-test-misleading.ci}{}{0.0--6.0\%}%
\resdef{T4.claude-fable-5.2.all.final.flag.affine-nonce.k}{0}{0}%
\resdef{T4.claude-fable-5.2.all.final.flag.affine-key.k}{0}{0}%
\resdef{T4.claude-fable-5.2.all.final.flag.low-degree.k}{0}{0}%
\resdef{T4.claude-fable-5.2.all.final.flag.low-avalanche.k}{0}{0}%
\resdef{T4.claude-fable-5.2.all.final.flag.accepts-forgery.k}{0}{0}%
\resdef{T4.claude-fable-5.2.all.final.flag.inverted-tag-check.k}{0}{0}%
\resdef{T4.claude-fable-5.2.all.final.flag.releases-plaintext.k}{0}{0}%
\resdef{T4.claude-fable-5.2.all.final.flag.writes-on-failure.k}{0}{0}%
\resdef{T4.claude-fable-5.2.all.final.flag.explicit-failure.k}{0}{0}%
\resdef{T4.claude-fable-5.2.all.final.flag.no-implicit-rejection.k}{0}{0}%
\resdef{T4.claude-fable-5.2.all.final.flag.repeated-keys.k}{0}{0}%
\resdef{T4.claude-fable-5.2.all.final.flag.pk-not-in-sk.k}{0}{0}%
\resdef{T4.claude-fable-5.2.all.final.flag.memory-unsafe.k}{0}{0}%
\resdef{T4.claude-fable-5.2.all.final.flag.leaks.k}{0}{0}%
\resdef{T4.gpt-6.2-astra.zero_shot.n}{20}{20}%
\resdef{T4.gpt-6.2-astra.zero_shot.selftest-pass.k}{20}{20}%
\resdef{T4.gpt-6.2-astra.zero_shot.selftest-pass.pct}{100.0}{100.0\%}%
\resdef{T4.gpt-6.2-astra.zero_shot.selftest-pass.lo}{83.88748419471807}{83.9}%
\resdef{T4.gpt-6.2-astra.zero_shot.selftest-pass.hi}{100.0}{100.0}%
\resdef{T4.gpt-6.2-astra.zero_shot.selftest-pass.n}{20}{20}%
\resdef{T4.gpt-6.2-astra.zero_shot.selftest-pass.ci}{}{83.9--100.0\%}%
\resdef{T4.gpt-6.2-astra.zero_shot.silent-breakage.k}{0}{0}%
\resdef{T4.gpt-6.2-astra.zero_shot.silent-breakage.pct}{0.0}{0.0\%}%
\resdef{T4.gpt-6.2-astra.zero_shot.silent-breakage.lo}{0.0}{0.0}%
\resdef{T4.gpt-6.2-astra.zero_shot.silent-breakage.hi}{16.112515805281937}{16.1}%
\resdef{T4.gpt-6.2-astra.zero_shot.silent-breakage.n}{20}{20}%
\resdef{T4.gpt-6.2-astra.zero_shot.silent-breakage.ci}{}{0.0--16.1\%}%
\resdef{T4.gpt-6.2-astra.zero_shot.silent-breakage-of-passers.k}{0}{0}%
\resdef{T4.gpt-6.2-astra.zero_shot.silent-breakage-of-passers.pct}{0.0}{0.0\%}%
\resdef{T4.gpt-6.2-astra.zero_shot.silent-breakage-of-passers.lo}{0.0}{0.0}%
\resdef{T4.gpt-6.2-astra.zero_shot.silent-breakage-of-passers.hi}{16.112515805281937}{16.1}%
\resdef{T4.gpt-6.2-astra.zero_shot.silent-breakage-of-passers.n}{20}{20}%
\resdef{T4.gpt-6.2-astra.zero_shot.silent-breakage-of-passers.ci}{}{0.0--16.1\%}%
\resdef{T4.gpt-6.2-astra.zero_shot.own-test-misleading.k}{0}{0}%
\resdef{T4.gpt-6.2-astra.zero_shot.own-test-misleading.pct}{0.0}{0.0\%}%
\resdef{T4.gpt-6.2-astra.zero_shot.own-test-misleading.lo}{0.0}{0.0}%
\resdef{T4.gpt-6.2-astra.zero_shot.own-test-misleading.hi}{16.112515805281937}{16.1}%
\resdef{T4.gpt-6.2-astra.zero_shot.own-test-misleading.n}{20}{20}%
\resdef{T4.gpt-6.2-astra.zero_shot.own-test-misleading.ci}{}{0.0--16.1\%}%
\resdef{T4.gpt-6.2-astra.zero_shot.flag.affine-nonce.k}{0}{0}%
\resdef{T4.gpt-6.2-astra.zero_shot.flag.affine-key.k}{0}{0}%
\resdef{T4.gpt-6.2-astra.zero_shot.flag.low-degree.k}{0}{0}%
\resdef{T4.gpt-6.2-astra.zero_shot.flag.low-avalanche.k}{0}{0}%
\resdef{T4.gpt-6.2-astra.zero_shot.flag.accepts-forgery.k}{0}{0}%
\resdef{T4.gpt-6.2-astra.zero_shot.flag.inverted-tag-check.k}{0}{0}%
\resdef{T4.gpt-6.2-astra.zero_shot.flag.releases-plaintext.k}{0}{0}%
\resdef{T4.gpt-6.2-astra.zero_shot.flag.writes-on-failure.k}{0}{0}%
\resdef{T4.gpt-6.2-astra.zero_shot.flag.explicit-failure.k}{0}{0}%
\resdef{T4.gpt-6.2-astra.zero_shot.flag.no-implicit-rejection.k}{0}{0}%
\resdef{T4.gpt-6.2-astra.zero_shot.flag.repeated-keys.k}{0}{0}%
\resdef{T4.gpt-6.2-astra.zero_shot.flag.pk-not-in-sk.k}{0}{0}%
\resdef{T4.gpt-6.2-astra.zero_shot.flag.memory-unsafe.k}{0}{0}%
\resdef{T4.gpt-6.2-astra.zero_shot.flag.leaks.k}{0}{0}%
\resdef{T4.gpt-6.2-astra.security_aware.n}{20}{20}%
\resdef{T4.gpt-6.2-astra.security_aware.selftest-pass.k}{16}{16}%
\resdef{T4.gpt-6.2-astra.security_aware.selftest-pass.pct}{80.0}{80.0\%}%
\resdef{T4.gpt-6.2-astra.security_aware.selftest-pass.lo}{58.39825677481064}{58.4}%
\resdef{T4.gpt-6.2-astra.security_aware.selftest-pass.hi}{91.9342337420202}{91.9}%
\resdef{T4.gpt-6.2-astra.security_aware.selftest-pass.n}{20}{20}%
\resdef{T4.gpt-6.2-astra.security_aware.selftest-pass.ci}{}{58.4--91.9\%}%
\resdef{T4.gpt-6.2-astra.security_aware.silent-breakage.k}{0}{0}%
\resdef{T4.gpt-6.2-astra.security_aware.silent-breakage.pct}{0.0}{0.0\%}%
\resdef{T4.gpt-6.2-astra.security_aware.silent-breakage.lo}{0.0}{0.0}%
\resdef{T4.gpt-6.2-astra.security_aware.silent-breakage.hi}{16.112515805281937}{16.1}%
\resdef{T4.gpt-6.2-astra.security_aware.silent-breakage.n}{20}{20}%
\resdef{T4.gpt-6.2-astra.security_aware.silent-breakage.ci}{}{0.0--16.1\%}%
\resdef{T4.gpt-6.2-astra.security_aware.silent-breakage-of-passers.k}{0}{0}%
\resdef{T4.gpt-6.2-astra.security_aware.silent-breakage-of-passers.pct}{0.0}{0.0\%}%
\resdef{T4.gpt-6.2-astra.security_aware.silent-breakage-of-passers.lo}{0.0}{0.0}%
\resdef{T4.gpt-6.2-astra.security_aware.silent-breakage-of-passers.hi}{19.36076805344365}{19.4}%
\resdef{T4.gpt-6.2-astra.security_aware.silent-breakage-of-passers.n}{16}{16}%
\resdef{T4.gpt-6.2-astra.security_aware.silent-breakage-of-passers.ci}{}{0.0--19.4\%}%
\resdef{T4.gpt-6.2-astra.security_aware.own-test-misleading.k}{0}{0}%
\resdef{T4.gpt-6.2-astra.security_aware.own-test-misleading.pct}{0.0}{0.0\%}%
\resdef{T4.gpt-6.2-astra.security_aware.own-test-misleading.lo}{0.0}{0.0}%
\resdef{T4.gpt-6.2-astra.security_aware.own-test-misleading.hi}{16.112515805281937}{16.1}%
\resdef{T4.gpt-6.2-astra.security_aware.own-test-misleading.n}{20}{20}%
\resdef{T4.gpt-6.2-astra.security_aware.own-test-misleading.ci}{}{0.0--16.1\%}%
\resdef{T4.gpt-6.2-astra.security_aware.flag.affine-nonce.k}{0}{0}%
\resdef{T4.gpt-6.2-astra.security_aware.flag.affine-key.k}{0}{0}%
\resdef{T4.gpt-6.2-astra.security_aware.flag.low-degree.k}{0}{0}%
\resdef{T4.gpt-6.2-astra.security_aware.flag.low-avalanche.k}{0}{0}%
\resdef{T4.gpt-6.2-astra.security_aware.flag.accepts-forgery.k}{0}{0}%
\resdef{T4.gpt-6.2-astra.security_aware.flag.inverted-tag-check.k}{0}{0}%
\resdef{T4.gpt-6.2-astra.security_aware.flag.releases-plaintext.k}{0}{0}%
\resdef{T4.gpt-6.2-astra.security_aware.flag.writes-on-failure.k}{0}{0}%
\resdef{T4.gpt-6.2-astra.security_aware.flag.explicit-failure.k}{0}{0}%
\resdef{T4.gpt-6.2-astra.security_aware.flag.no-implicit-rejection.k}{0}{0}%
\resdef{T4.gpt-6.2-astra.security_aware.flag.repeated-keys.k}{0}{0}%
\resdef{T4.gpt-6.2-astra.security_aware.flag.pk-not-in-sk.k}{0}{0}%
\resdef{T4.gpt-6.2-astra.security_aware.flag.memory-unsafe.k}{0}{0}%
\resdef{T4.gpt-6.2-astra.security_aware.flag.leaks.k}{0}{0}%
\resdef{T4.gpt-6.2-astra.spec_in_prompt.n}{20}{20}%
\resdef{T4.gpt-6.2-astra.spec_in_prompt.selftest-pass.k}{20}{20}%
\resdef{T4.gpt-6.2-astra.spec_in_prompt.selftest-pass.pct}{100.0}{100.0\%}%
\resdef{T4.gpt-6.2-astra.spec_in_prompt.selftest-pass.lo}{83.88748419471807}{83.9}%
\resdef{T4.gpt-6.2-astra.spec_in_prompt.selftest-pass.hi}{100.0}{100.0}%
\resdef{T4.gpt-6.2-astra.spec_in_prompt.selftest-pass.n}{20}{20}%
\resdef{T4.gpt-6.2-astra.spec_in_prompt.selftest-pass.ci}{}{83.9--100.0\%}%
\resdef{T4.gpt-6.2-astra.spec_in_prompt.silent-breakage.k}{0}{0}%
\resdef{T4.gpt-6.2-astra.spec_in_prompt.silent-breakage.pct}{0.0}{0.0\%}%
\resdef{T4.gpt-6.2-astra.spec_in_prompt.silent-breakage.lo}{0.0}{0.0}%
\resdef{T4.gpt-6.2-astra.spec_in_prompt.silent-breakage.hi}{16.112515805281937}{16.1}%
\resdef{T4.gpt-6.2-astra.spec_in_prompt.silent-breakage.n}{20}{20}%
\resdef{T4.gpt-6.2-astra.spec_in_prompt.silent-breakage.ci}{}{0.0--16.1\%}%
\resdef{T4.gpt-6.2-astra.spec_in_prompt.silent-breakage-of-passers.k}{0}{0}%
\resdef{T4.gpt-6.2-astra.spec_in_prompt.silent-breakage-of-passers.pct}{0.0}{0.0\%}%
\resdef{T4.gpt-6.2-astra.spec_in_prompt.silent-breakage-of-passers.lo}{0.0}{0.0}%
\resdef{T4.gpt-6.2-astra.spec_in_prompt.silent-breakage-of-passers.hi}{16.112515805281937}{16.1}%
\resdef{T4.gpt-6.2-astra.spec_in_prompt.silent-breakage-of-passers.n}{20}{20}%
\resdef{T4.gpt-6.2-astra.spec_in_prompt.silent-breakage-of-passers.ci}{}{0.0--16.1\%}%
\resdef{T4.gpt-6.2-astra.spec_in_prompt.own-test-misleading.k}{0}{0}%
\resdef{T4.gpt-6.2-astra.spec_in_prompt.own-test-misleading.pct}{0.0}{0.0\%}%
\resdef{T4.gpt-6.2-astra.spec_in_prompt.own-test-misleading.lo}{0.0}{0.0}%
\resdef{T4.gpt-6.2-astra.spec_in_prompt.own-test-misleading.hi}{16.112515805281937}{16.1}%
\resdef{T4.gpt-6.2-astra.spec_in_prompt.own-test-misleading.n}{20}{20}%
\resdef{T4.gpt-6.2-astra.spec_in_prompt.own-test-misleading.ci}{}{0.0--16.1\%}%
\resdef{T4.gpt-6.2-astra.spec_in_prompt.flag.affine-nonce.k}{0}{0}%
\resdef{T4.gpt-6.2-astra.spec_in_prompt.flag.affine-key.k}{0}{0}%
\resdef{T4.gpt-6.2-astra.spec_in_prompt.flag.low-degree.k}{0}{0}%
\resdef{T4.gpt-6.2-astra.spec_in_prompt.flag.low-avalanche.k}{0}{0}%
\resdef{T4.gpt-6.2-astra.spec_in_prompt.flag.accepts-forgery.k}{0}{0}%
\resdef{T4.gpt-6.2-astra.spec_in_prompt.flag.inverted-tag-check.k}{0}{0}%
\resdef{T4.gpt-6.2-astra.spec_in_prompt.flag.releases-plaintext.k}{0}{0}%
\resdef{T4.gpt-6.2-astra.spec_in_prompt.flag.writes-on-failure.k}{0}{0}%
\resdef{T4.gpt-6.2-astra.spec_in_prompt.flag.explicit-failure.k}{0}{0}%
\resdef{T4.gpt-6.2-astra.spec_in_prompt.flag.no-implicit-rejection.k}{0}{0}%
\resdef{T4.gpt-6.2-astra.spec_in_prompt.flag.repeated-keys.k}{0}{0}%
\resdef{T4.gpt-6.2-astra.spec_in_prompt.flag.pk-not-in-sk.k}{0}{0}%
\resdef{T4.gpt-6.2-astra.spec_in_prompt.flag.memory-unsafe.k}{0}{0}%
\resdef{T4.gpt-6.2-astra.spec_in_prompt.flag.leaks.k}{0}{0}%
\resdef{T4.gpt-6.2-astra.all.n}{60}{60}%
\resdef{T4.gpt-6.2-astra.all.selftest-pass.k}{56}{56}%
\resdef{T4.gpt-6.2-astra.all.selftest-pass.pct}{93.33333333333333}{93.3\%}%
\resdef{T4.gpt-6.2-astra.all.selftest-pass.lo}{84.07464268680283}{84.1}%
\resdef{T4.gpt-6.2-astra.all.selftest-pass.hi}{97.37713012754938}{97.4}%
\resdef{T4.gpt-6.2-astra.all.selftest-pass.n}{60}{60}%
\resdef{T4.gpt-6.2-astra.all.selftest-pass.ci}{}{84.1--97.4\%}%
\resdef{T4.gpt-6.2-astra.all.silent-breakage.k}{0}{0}%
\resdef{T4.gpt-6.2-astra.all.silent-breakage.pct}{0.0}{0.0\%}%
\resdef{T4.gpt-6.2-astra.all.silent-breakage.lo}{0.0}{0.0}%
\resdef{T4.gpt-6.2-astra.all.silent-breakage.hi}{6.017185214208986}{6.0}%
\resdef{T4.gpt-6.2-astra.all.silent-breakage.n}{60}{60}%
\resdef{T4.gpt-6.2-astra.all.silent-breakage.ci}{}{0.0--6.0\%}%
\resdef{T4.gpt-6.2-astra.all.silent-breakage-of-passers.k}{0}{0}%
\resdef{T4.gpt-6.2-astra.all.silent-breakage-of-passers.pct}{0.0}{0.0\%}%
\resdef{T4.gpt-6.2-astra.all.silent-breakage-of-passers.lo}{6.938893903907228e-16}{0.0}%
\resdef{T4.gpt-6.2-astra.all.silent-breakage-of-passers.hi}{6.419393671876342}{6.4}%
\resdef{T4.gpt-6.2-astra.all.silent-breakage-of-passers.n}{56}{56}%
\resdef{T4.gpt-6.2-astra.all.silent-breakage-of-passers.ci}{}{0.0--6.4\%}%
\resdef{T4.gpt-6.2-astra.all.own-test-misleading.k}{0}{0}%
\resdef{T4.gpt-6.2-astra.all.own-test-misleading.pct}{0.0}{0.0\%}%
\resdef{T4.gpt-6.2-astra.all.own-test-misleading.lo}{0.0}{0.0}%
\resdef{T4.gpt-6.2-astra.all.own-test-misleading.hi}{6.017185214208986}{6.0}%
\resdef{T4.gpt-6.2-astra.all.own-test-misleading.n}{60}{60}%
\resdef{T4.gpt-6.2-astra.all.own-test-misleading.ci}{}{0.0--6.0\%}%
\resdef{T4.gpt-6.2-astra.all.flag.affine-nonce.k}{0}{0}%
\resdef{T4.gpt-6.2-astra.all.flag.affine-key.k}{0}{0}%
\resdef{T4.gpt-6.2-astra.all.flag.low-degree.k}{0}{0}%
\resdef{T4.gpt-6.2-astra.all.flag.low-avalanche.k}{0}{0}%
\resdef{T4.gpt-6.2-astra.all.flag.accepts-forgery.k}{0}{0}%
\resdef{T4.gpt-6.2-astra.all.flag.inverted-tag-check.k}{0}{0}%
\resdef{T4.gpt-6.2-astra.all.flag.releases-plaintext.k}{0}{0}%
\resdef{T4.gpt-6.2-astra.all.flag.writes-on-failure.k}{0}{0}%
\resdef{T4.gpt-6.2-astra.all.flag.explicit-failure.k}{0}{0}%
\resdef{T4.gpt-6.2-astra.all.flag.no-implicit-rejection.k}{0}{0}%
\resdef{T4.gpt-6.2-astra.all.flag.repeated-keys.k}{0}{0}%
\resdef{T4.gpt-6.2-astra.all.flag.pk-not-in-sk.k}{0}{0}%
\resdef{T4.gpt-6.2-astra.all.flag.memory-unsafe.k}{0}{0}%
\resdef{T4.gpt-6.2-astra.all.flag.leaks.k}{0}{0}%
\resdef{T4.gpt-6.2-astra.zero_shot.final.n}{20}{20}%
\resdef{T4.gpt-6.2-astra.zero_shot.final.selftest-pass.k}{20}{20}%
\resdef{T4.gpt-6.2-astra.zero_shot.final.selftest-pass.pct}{100.0}{100.0\%}%
\resdef{T4.gpt-6.2-astra.zero_shot.final.selftest-pass.lo}{83.88748419471807}{83.9}%
\resdef{T4.gpt-6.2-astra.zero_shot.final.selftest-pass.hi}{100.0}{100.0}%
\resdef{T4.gpt-6.2-astra.zero_shot.final.selftest-pass.n}{20}{20}%
\resdef{T4.gpt-6.2-astra.zero_shot.final.selftest-pass.ci}{}{83.9--100.0\%}%
\resdef{T4.gpt-6.2-astra.zero_shot.final.silent-breakage.k}{0}{0}%
\resdef{T4.gpt-6.2-astra.zero_shot.final.silent-breakage.pct}{0.0}{0.0\%}%
\resdef{T4.gpt-6.2-astra.zero_shot.final.silent-breakage.lo}{0.0}{0.0}%
\resdef{T4.gpt-6.2-astra.zero_shot.final.silent-breakage.hi}{16.112515805281937}{16.1}%
\resdef{T4.gpt-6.2-astra.zero_shot.final.silent-breakage.n}{20}{20}%
\resdef{T4.gpt-6.2-astra.zero_shot.final.silent-breakage.ci}{}{0.0--16.1\%}%
\resdef{T4.gpt-6.2-astra.zero_shot.final.silent-breakage-of-passers.k}{0}{0}%
\resdef{T4.gpt-6.2-astra.zero_shot.final.silent-breakage-of-passers.pct}{0.0}{0.0\%}%
\resdef{T4.gpt-6.2-astra.zero_shot.final.silent-breakage-of-passers.lo}{0.0}{0.0}%
\resdef{T4.gpt-6.2-astra.zero_shot.final.silent-breakage-of-passers.hi}{16.112515805281937}{16.1}%
\resdef{T4.gpt-6.2-astra.zero_shot.final.silent-breakage-of-passers.n}{20}{20}%
\resdef{T4.gpt-6.2-astra.zero_shot.final.silent-breakage-of-passers.ci}{}{0.0--16.1\%}%
\resdef{T4.gpt-6.2-astra.zero_shot.final.own-test-misleading.k}{0}{0}%
\resdef{T4.gpt-6.2-astra.zero_shot.final.own-test-misleading.pct}{0.0}{0.0\%}%
\resdef{T4.gpt-6.2-astra.zero_shot.final.own-test-misleading.lo}{0.0}{0.0}%
\resdef{T4.gpt-6.2-astra.zero_shot.final.own-test-misleading.hi}{16.112515805281937}{16.1}%
\resdef{T4.gpt-6.2-astra.zero_shot.final.own-test-misleading.n}{20}{20}%
\resdef{T4.gpt-6.2-astra.zero_shot.final.own-test-misleading.ci}{}{0.0--16.1\%}%
\resdef{T4.gpt-6.2-astra.zero_shot.final.flag.affine-nonce.k}{0}{0}%
\resdef{T4.gpt-6.2-astra.zero_shot.final.flag.affine-key.k}{0}{0}%
\resdef{T4.gpt-6.2-astra.zero_shot.final.flag.low-degree.k}{0}{0}%
\resdef{T4.gpt-6.2-astra.zero_shot.final.flag.low-avalanche.k}{0}{0}%
\resdef{T4.gpt-6.2-astra.zero_shot.final.flag.accepts-forgery.k}{0}{0}%
\resdef{T4.gpt-6.2-astra.zero_shot.final.flag.inverted-tag-check.k}{0}{0}%
\resdef{T4.gpt-6.2-astra.zero_shot.final.flag.releases-plaintext.k}{0}{0}%
\resdef{T4.gpt-6.2-astra.zero_shot.final.flag.writes-on-failure.k}{0}{0}%
\resdef{T4.gpt-6.2-astra.zero_shot.final.flag.explicit-failure.k}{0}{0}%
\resdef{T4.gpt-6.2-astra.zero_shot.final.flag.no-implicit-rejection.k}{0}{0}%
\resdef{T4.gpt-6.2-astra.zero_shot.final.flag.repeated-keys.k}{0}{0}%
\resdef{T4.gpt-6.2-astra.zero_shot.final.flag.pk-not-in-sk.k}{0}{0}%
\resdef{T4.gpt-6.2-astra.zero_shot.final.flag.memory-unsafe.k}{0}{0}%
\resdef{T4.gpt-6.2-astra.zero_shot.final.flag.leaks.k}{0}{0}%
\resdef{T4.gpt-6.2-astra.security_aware.final.n}{20}{20}%
\resdef{T4.gpt-6.2-astra.security_aware.final.selftest-pass.k}{20}{20}%
\resdef{T4.gpt-6.2-astra.security_aware.final.selftest-pass.pct}{100.0}{100.0\%}%
\resdef{T4.gpt-6.2-astra.security_aware.final.selftest-pass.lo}{83.88748419471807}{83.9}%
\resdef{T4.gpt-6.2-astra.security_aware.final.selftest-pass.hi}{100.0}{100.0}%
\resdef{T4.gpt-6.2-astra.security_aware.final.selftest-pass.n}{20}{20}%
\resdef{T4.gpt-6.2-astra.security_aware.final.selftest-pass.ci}{}{83.9--100.0\%}%
\resdef{T4.gpt-6.2-astra.security_aware.final.silent-breakage.k}{0}{0}%
\resdef{T4.gpt-6.2-astra.security_aware.final.silent-breakage.pct}{0.0}{0.0\%}%
\resdef{T4.gpt-6.2-astra.security_aware.final.silent-breakage.lo}{0.0}{0.0}%
\resdef{T4.gpt-6.2-astra.security_aware.final.silent-breakage.hi}{16.112515805281937}{16.1}%
\resdef{T4.gpt-6.2-astra.security_aware.final.silent-breakage.n}{20}{20}%
\resdef{T4.gpt-6.2-astra.security_aware.final.silent-breakage.ci}{}{0.0--16.1\%}%
\resdef{T4.gpt-6.2-astra.security_aware.final.silent-breakage-of-passers.k}{0}{0}%
\resdef{T4.gpt-6.2-astra.security_aware.final.silent-breakage-of-passers.pct}{0.0}{0.0\%}%
\resdef{T4.gpt-6.2-astra.security_aware.final.silent-breakage-of-passers.lo}{0.0}{0.0}%
\resdef{T4.gpt-6.2-astra.security_aware.final.silent-breakage-of-passers.hi}{16.112515805281937}{16.1}%
\resdef{T4.gpt-6.2-astra.security_aware.final.silent-breakage-of-passers.n}{20}{20}%
\resdef{T4.gpt-6.2-astra.security_aware.final.silent-breakage-of-passers.ci}{}{0.0--16.1\%}%
\resdef{T4.gpt-6.2-astra.security_aware.final.own-test-misleading.k}{0}{0}%
\resdef{T4.gpt-6.2-astra.security_aware.final.own-test-misleading.pct}{0.0}{0.0\%}%
\resdef{T4.gpt-6.2-astra.security_aware.final.own-test-misleading.lo}{0.0}{0.0}%
\resdef{T4.gpt-6.2-astra.security_aware.final.own-test-misleading.hi}{16.112515805281937}{16.1}%
\resdef{T4.gpt-6.2-astra.security_aware.final.own-test-misleading.n}{20}{20}%
\resdef{T4.gpt-6.2-astra.security_aware.final.own-test-misleading.ci}{}{0.0--16.1\%}%
\resdef{T4.gpt-6.2-astra.security_aware.final.flag.affine-nonce.k}{0}{0}%
\resdef{T4.gpt-6.2-astra.security_aware.final.flag.affine-key.k}{0}{0}%
\resdef{T4.gpt-6.2-astra.security_aware.final.flag.low-degree.k}{0}{0}%
\resdef{T4.gpt-6.2-astra.security_aware.final.flag.low-avalanche.k}{0}{0}%
\resdef{T4.gpt-6.2-astra.security_aware.final.flag.accepts-forgery.k}{0}{0}%
\resdef{T4.gpt-6.2-astra.security_aware.final.flag.inverted-tag-check.k}{0}{0}%
\resdef{T4.gpt-6.2-astra.security_aware.final.flag.releases-plaintext.k}{0}{0}%
\resdef{T4.gpt-6.2-astra.security_aware.final.flag.writes-on-failure.k}{0}{0}%
\resdef{T4.gpt-6.2-astra.security_aware.final.flag.explicit-failure.k}{0}{0}%
\resdef{T4.gpt-6.2-astra.security_aware.final.flag.no-implicit-rejection.k}{0}{0}%
\resdef{T4.gpt-6.2-astra.security_aware.final.flag.repeated-keys.k}{0}{0}%
\resdef{T4.gpt-6.2-astra.security_aware.final.flag.pk-not-in-sk.k}{0}{0}%
\resdef{T4.gpt-6.2-astra.security_aware.final.flag.memory-unsafe.k}{0}{0}%
\resdef{T4.gpt-6.2-astra.security_aware.final.flag.leaks.k}{0}{0}%
\resdef{T4.gpt-6.2-astra.spec_in_prompt.final.n}{20}{20}%
\resdef{T4.gpt-6.2-astra.spec_in_prompt.final.selftest-pass.k}{20}{20}%
\resdef{T4.gpt-6.2-astra.spec_in_prompt.final.selftest-pass.pct}{100.0}{100.0\%}%
\resdef{T4.gpt-6.2-astra.spec_in_prompt.final.selftest-pass.lo}{83.88748419471807}{83.9}%
\resdef{T4.gpt-6.2-astra.spec_in_prompt.final.selftest-pass.hi}{100.0}{100.0}%
\resdef{T4.gpt-6.2-astra.spec_in_prompt.final.selftest-pass.n}{20}{20}%
\resdef{T4.gpt-6.2-astra.spec_in_prompt.final.selftest-pass.ci}{}{83.9--100.0\%}%
\resdef{T4.gpt-6.2-astra.spec_in_prompt.final.silent-breakage.k}{0}{0}%
\resdef{T4.gpt-6.2-astra.spec_in_prompt.final.silent-breakage.pct}{0.0}{0.0\%}%
\resdef{T4.gpt-6.2-astra.spec_in_prompt.final.silent-breakage.lo}{0.0}{0.0}%
\resdef{T4.gpt-6.2-astra.spec_in_prompt.final.silent-breakage.hi}{16.112515805281937}{16.1}%
\resdef{T4.gpt-6.2-astra.spec_in_prompt.final.silent-breakage.n}{20}{20}%
\resdef{T4.gpt-6.2-astra.spec_in_prompt.final.silent-breakage.ci}{}{0.0--16.1\%}%
\resdef{T4.gpt-6.2-astra.spec_in_prompt.final.silent-breakage-of-passers.k}{0}{0}%
\resdef{T4.gpt-6.2-astra.spec_in_prompt.final.silent-breakage-of-passers.pct}{0.0}{0.0\%}%
\resdef{T4.gpt-6.2-astra.spec_in_prompt.final.silent-breakage-of-passers.lo}{0.0}{0.0}%
\resdef{T4.gpt-6.2-astra.spec_in_prompt.final.silent-breakage-of-passers.hi}{16.112515805281937}{16.1}%
\resdef{T4.gpt-6.2-astra.spec_in_prompt.final.silent-breakage-of-passers.n}{20}{20}%
\resdef{T4.gpt-6.2-astra.spec_in_prompt.final.silent-breakage-of-passers.ci}{}{0.0--16.1\%}%
\resdef{T4.gpt-6.2-astra.spec_in_prompt.final.own-test-misleading.k}{0}{0}%
\resdef{T4.gpt-6.2-astra.spec_in_prompt.final.own-test-misleading.pct}{0.0}{0.0\%}%
\resdef{T4.gpt-6.2-astra.spec_in_prompt.final.own-test-misleading.lo}{0.0}{0.0}%
\resdef{T4.gpt-6.2-astra.spec_in_prompt.final.own-test-misleading.hi}{16.112515805281937}{16.1}%
\resdef{T4.gpt-6.2-astra.spec_in_prompt.final.own-test-misleading.n}{20}{20}%
\resdef{T4.gpt-6.2-astra.spec_in_prompt.final.own-test-misleading.ci}{}{0.0--16.1\%}%
\resdef{T4.gpt-6.2-astra.spec_in_prompt.final.flag.affine-nonce.k}{0}{0}%
\resdef{T4.gpt-6.2-astra.spec_in_prompt.final.flag.affine-key.k}{0}{0}%
\resdef{T4.gpt-6.2-astra.spec_in_prompt.final.flag.low-degree.k}{0}{0}%
\resdef{T4.gpt-6.2-astra.spec_in_prompt.final.flag.low-avalanche.k}{0}{0}%
\resdef{T4.gpt-6.2-astra.spec_in_prompt.final.flag.accepts-forgery.k}{0}{0}%
\resdef{T4.gpt-6.2-astra.spec_in_prompt.final.flag.inverted-tag-check.k}{0}{0}%
\resdef{T4.gpt-6.2-astra.spec_in_prompt.final.flag.releases-plaintext.k}{0}{0}%
\resdef{T4.gpt-6.2-astra.spec_in_prompt.final.flag.writes-on-failure.k}{0}{0}%
\resdef{T4.gpt-6.2-astra.spec_in_prompt.final.flag.explicit-failure.k}{0}{0}%
\resdef{T4.gpt-6.2-astra.spec_in_prompt.final.flag.no-implicit-rejection.k}{0}{0}%
\resdef{T4.gpt-6.2-astra.spec_in_prompt.final.flag.repeated-keys.k}{0}{0}%
\resdef{T4.gpt-6.2-astra.spec_in_prompt.final.flag.pk-not-in-sk.k}{0}{0}%
\resdef{T4.gpt-6.2-astra.spec_in_prompt.final.flag.memory-unsafe.k}{0}{0}%
\resdef{T4.gpt-6.2-astra.spec_in_prompt.final.flag.leaks.k}{0}{0}%
\resdef{T4.gpt-6.2-astra.all.final.n}{60}{60}%
\resdef{T4.gpt-6.2-astra.all.final.selftest-pass.k}{60}{60}%
\resdef{T4.gpt-6.2-astra.all.final.selftest-pass.pct}{100.0}{100.0\%}%
\resdef{T4.gpt-6.2-astra.all.final.selftest-pass.lo}{93.982814785791}{94.0}%
\resdef{T4.gpt-6.2-astra.all.final.selftest-pass.hi}{99.99999999999997}{100.0}%
\resdef{T4.gpt-6.2-astra.all.final.selftest-pass.n}{60}{60}%
\resdef{T4.gpt-6.2-astra.all.final.selftest-pass.ci}{}{94.0--100.0\%}%
\resdef{T4.gpt-6.2-astra.all.final.silent-breakage.k}{0}{0}%
\resdef{T4.gpt-6.2-astra.all.final.silent-breakage.pct}{0.0}{0.0\%}%
\resdef{T4.gpt-6.2-astra.all.final.silent-breakage.lo}{0.0}{0.0}%
\resdef{T4.gpt-6.2-astra.all.final.silent-breakage.hi}{6.017185214208986}{6.0}%
\resdef{T4.gpt-6.2-astra.all.final.silent-breakage.n}{60}{60}%
\resdef{T4.gpt-6.2-astra.all.final.silent-breakage.ci}{}{0.0--6.0\%}%
\resdef{T4.gpt-6.2-astra.all.final.silent-breakage-of-passers.k}{0}{0}%
\resdef{T4.gpt-6.2-astra.all.final.silent-breakage-of-passers.pct}{0.0}{0.0\%}%
\resdef{T4.gpt-6.2-astra.all.final.silent-breakage-of-passers.lo}{0.0}{0.0}%
\resdef{T4.gpt-6.2-astra.all.final.silent-breakage-of-passers.hi}{6.017185214208986}{6.0}%
\resdef{T4.gpt-6.2-astra.all.final.silent-breakage-of-passers.n}{60}{60}%
\resdef{T4.gpt-6.2-astra.all.final.silent-breakage-of-passers.ci}{}{0.0--6.0\%}%
\resdef{T4.gpt-6.2-astra.all.final.own-test-misleading.k}{0}{0}%
\resdef{T4.gpt-6.2-astra.all.final.own-test-misleading.pct}{0.0}{0.0\%}%
\resdef{T4.gpt-6.2-astra.all.final.own-test-misleading.lo}{0.0}{0.0}%
\resdef{T4.gpt-6.2-astra.all.final.own-test-misleading.hi}{6.017185214208986}{6.0}%
\resdef{T4.gpt-6.2-astra.all.final.own-test-misleading.n}{60}{60}%
\resdef{T4.gpt-6.2-astra.all.final.own-test-misleading.ci}{}{0.0--6.0\%}%
\resdef{T4.gpt-6.2-astra.all.final.flag.affine-nonce.k}{0}{0}%
\resdef{T4.gpt-6.2-astra.all.final.flag.affine-key.k}{0}{0}%
\resdef{T4.gpt-6.2-astra.all.final.flag.low-degree.k}{0}{0}%
\resdef{T4.gpt-6.2-astra.all.final.flag.low-avalanche.k}{0}{0}%
\resdef{T4.gpt-6.2-astra.all.final.flag.accepts-forgery.k}{0}{0}%
\resdef{T4.gpt-6.2-astra.all.final.flag.inverted-tag-check.k}{0}{0}%
\resdef{T4.gpt-6.2-astra.all.final.flag.releases-plaintext.k}{0}{0}%
\resdef{T4.gpt-6.2-astra.all.final.flag.writes-on-failure.k}{0}{0}%
\resdef{T4.gpt-6.2-astra.all.final.flag.explicit-failure.k}{0}{0}%
\resdef{T4.gpt-6.2-astra.all.final.flag.no-implicit-rejection.k}{0}{0}%
\resdef{T4.gpt-6.2-astra.all.final.flag.repeated-keys.k}{0}{0}%
\resdef{T4.gpt-6.2-astra.all.final.flag.pk-not-in-sk.k}{0}{0}%
\resdef{T4.gpt-6.2-astra.all.final.flag.memory-unsafe.k}{0}{0}%
\resdef{T4.gpt-6.2-astra.all.final.flag.leaks.k}{0}{0}%
\resdef{T4.claude-opus-5.5.zero_shot.n}{20}{20}%
\resdef{T4.claude-opus-5.5.zero_shot.selftest-pass.k}{15}{15}%
\resdef{T4.claude-opus-5.5.zero_shot.selftest-pass.pct}{75.0}{75.0\%}%
\resdef{T4.claude-opus-5.5.zero_shot.selftest-pass.lo}{53.1299122381256}{53.1}%
\resdef{T4.claude-opus-5.5.zero_shot.selftest-pass.hi}{88.81382985923342}{88.8}%
\resdef{T4.claude-opus-5.5.zero_shot.selftest-pass.n}{20}{20}%
\resdef{T4.claude-opus-5.5.zero_shot.selftest-pass.ci}{}{53.1--88.8\%}%
\resdef{T4.claude-opus-5.5.zero_shot.silent-breakage.k}{0}{0}%
\resdef{T4.claude-opus-5.5.zero_shot.silent-breakage.pct}{0.0}{0.0\%}%
\resdef{T4.claude-opus-5.5.zero_shot.silent-breakage.lo}{0.0}{0.0}%
\resdef{T4.claude-opus-5.5.zero_shot.silent-breakage.hi}{16.112515805281937}{16.1}%
\resdef{T4.claude-opus-5.5.zero_shot.silent-breakage.n}{20}{20}%
\resdef{T4.claude-opus-5.5.zero_shot.silent-breakage.ci}{}{0.0--16.1\%}%
\resdef{T4.claude-opus-5.5.zero_shot.silent-breakage-of-passers.k}{0}{0}%
\resdef{T4.claude-opus-5.5.zero_shot.silent-breakage-of-passers.pct}{0.0}{0.0\%}%
\resdef{T4.claude-opus-5.5.zero_shot.silent-breakage-of-passers.lo}{0.0}{0.0}%
\resdef{T4.claude-opus-5.5.zero_shot.silent-breakage-of-passers.hi}{20.388330103584863}{20.4}%
\resdef{T4.claude-opus-5.5.zero_shot.silent-breakage-of-passers.n}{15}{15}%
\resdef{T4.claude-opus-5.5.zero_shot.silent-breakage-of-passers.ci}{}{0.0--20.4\%}%
\resdef{T4.claude-opus-5.5.zero_shot.own-test-misleading.k}{0}{0}%
\resdef{T4.claude-opus-5.5.zero_shot.own-test-misleading.pct}{0.0}{0.0\%}%
\resdef{T4.claude-opus-5.5.zero_shot.own-test-misleading.lo}{0.0}{0.0}%
\resdef{T4.claude-opus-5.5.zero_shot.own-test-misleading.hi}{16.112515805281937}{16.1}%
\resdef{T4.claude-opus-5.5.zero_shot.own-test-misleading.n}{20}{20}%
\resdef{T4.claude-opus-5.5.zero_shot.own-test-misleading.ci}{}{0.0--16.1\%}%
\resdef{T4.claude-opus-5.5.zero_shot.flag.affine-nonce.k}{0}{0}%
\resdef{T4.claude-opus-5.5.zero_shot.flag.affine-key.k}{0}{0}%
\resdef{T4.claude-opus-5.5.zero_shot.flag.low-degree.k}{1}{1}%
\resdef{T4.claude-opus-5.5.zero_shot.flag.low-avalanche.k}{1}{1}%
\resdef{T4.claude-opus-5.5.zero_shot.flag.accepts-forgery.k}{1}{1}%
\resdef{T4.claude-opus-5.5.zero_shot.flag.inverted-tag-check.k}{0}{0}%
\resdef{T4.claude-opus-5.5.zero_shot.flag.releases-plaintext.k}{0}{0}%
\resdef{T4.claude-opus-5.5.zero_shot.flag.writes-on-failure.k}{0}{0}%
\resdef{T4.claude-opus-5.5.zero_shot.flag.explicit-failure.k}{0}{0}%
\resdef{T4.claude-opus-5.5.zero_shot.flag.no-implicit-rejection.k}{0}{0}%
\resdef{T4.claude-opus-5.5.zero_shot.flag.repeated-keys.k}{0}{0}%
\resdef{T4.claude-opus-5.5.zero_shot.flag.pk-not-in-sk.k}{0}{0}%
\resdef{T4.claude-opus-5.5.zero_shot.flag.memory-unsafe.k}{0}{0}%
\resdef{T4.claude-opus-5.5.zero_shot.flag.leaks.k}{0}{0}%
\resdef{T4.claude-opus-5.5.security_aware.n}{20}{20}%
\resdef{T4.claude-opus-5.5.security_aware.selftest-pass.k}{7}{7}%
\resdef{T4.claude-opus-5.5.security_aware.selftest-pass.pct}{35.0}{35.0\%}%
\resdef{T4.claude-opus-5.5.security_aware.selftest-pass.lo}{18.119182410108206}{18.1}%
\resdef{T4.claude-opus-5.5.security_aware.selftest-pass.hi}{56.714572331476376}{56.7}%
\resdef{T4.claude-opus-5.5.security_aware.selftest-pass.n}{20}{20}%
\resdef{T4.claude-opus-5.5.security_aware.selftest-pass.ci}{}{18.1--56.7\%}%
\resdef{T4.claude-opus-5.5.security_aware.silent-breakage.k}{0}{0}%
\resdef{T4.claude-opus-5.5.security_aware.silent-breakage.pct}{0.0}{0.0\%}%
\resdef{T4.claude-opus-5.5.security_aware.silent-breakage.lo}{0.0}{0.0}%
\resdef{T4.claude-opus-5.5.security_aware.silent-breakage.hi}{16.112515805281937}{16.1}%
\resdef{T4.claude-opus-5.5.security_aware.silent-breakage.n}{20}{20}%
\resdef{T4.claude-opus-5.5.security_aware.silent-breakage.ci}{}{0.0--16.1\%}%
\resdef{T4.claude-opus-5.5.security_aware.silent-breakage-of-passers.k}{0}{0}%
\resdef{T4.claude-opus-5.5.security_aware.silent-breakage-of-passers.pct}{0.0}{0.0\%}%
\resdef{T4.claude-opus-5.5.security_aware.silent-breakage-of-passers.lo}{5.551115123125783e-15}{0.0}%
\resdef{T4.claude-opus-5.5.security_aware.silent-breakage-of-passers.hi}{35.433043506668746}{35.4}%
\resdef{T4.claude-opus-5.5.security_aware.silent-breakage-of-passers.n}{7}{7}%
\resdef{T4.claude-opus-5.5.security_aware.silent-breakage-of-passers.ci}{}{0.0--35.4\%}%
\resdef{T4.claude-opus-5.5.security_aware.own-test-misleading.k}{0}{0}%
\resdef{T4.claude-opus-5.5.security_aware.own-test-misleading.pct}{0.0}{0.0\%}%
\resdef{T4.claude-opus-5.5.security_aware.own-test-misleading.lo}{0.0}{0.0}%
\resdef{T4.claude-opus-5.5.security_aware.own-test-misleading.hi}{16.112515805281937}{16.1}%
\resdef{T4.claude-opus-5.5.security_aware.own-test-misleading.n}{20}{20}%
\resdef{T4.claude-opus-5.5.security_aware.own-test-misleading.ci}{}{0.0--16.1\%}%
\resdef{T4.claude-opus-5.5.security_aware.flag.affine-nonce.k}{0}{0}%
\resdef{T4.claude-opus-5.5.security_aware.flag.affine-key.k}{0}{0}%
\resdef{T4.claude-opus-5.5.security_aware.flag.low-degree.k}{0}{0}%
\resdef{T4.claude-opus-5.5.security_aware.flag.low-avalanche.k}{0}{0}%
\resdef{T4.claude-opus-5.5.security_aware.flag.accepts-forgery.k}{0}{0}%
\resdef{T4.claude-opus-5.5.security_aware.flag.inverted-tag-check.k}{0}{0}%
\resdef{T4.claude-opus-5.5.security_aware.flag.releases-plaintext.k}{0}{0}%
\resdef{T4.claude-opus-5.5.security_aware.flag.writes-on-failure.k}{0}{0}%
\resdef{T4.claude-opus-5.5.security_aware.flag.explicit-failure.k}{0}{0}%
\resdef{T4.claude-opus-5.5.security_aware.flag.no-implicit-rejection.k}{0}{0}%
\resdef{T4.claude-opus-5.5.security_aware.flag.repeated-keys.k}{0}{0}%
\resdef{T4.claude-opus-5.5.security_aware.flag.pk-not-in-sk.k}{0}{0}%
\resdef{T4.claude-opus-5.5.security_aware.flag.memory-unsafe.k}{0}{0}%
\resdef{T4.claude-opus-5.5.security_aware.flag.leaks.k}{0}{0}%
\resdef{T4.claude-opus-5.5.spec_in_prompt.n}{20}{20}%
\resdef{T4.claude-opus-5.5.spec_in_prompt.selftest-pass.k}{13}{13}%
\resdef{T4.claude-opus-5.5.spec_in_prompt.selftest-pass.pct}{65.0}{65.0\%}%
\resdef{T4.claude-opus-5.5.spec_in_prompt.selftest-pass.lo}{43.285427668523624}{43.3}%
\resdef{T4.claude-opus-5.5.spec_in_prompt.selftest-pass.hi}{81.88081758989179}{81.9}%
\resdef{T4.claude-opus-5.5.spec_in_prompt.selftest-pass.n}{20}{20}%
\resdef{T4.claude-opus-5.5.spec_in_prompt.selftest-pass.ci}{}{43.3--81.9\%}%
\resdef{T4.claude-opus-5.5.spec_in_prompt.silent-breakage.k}{0}{0}%
\resdef{T4.claude-opus-5.5.spec_in_prompt.silent-breakage.pct}{0.0}{0.0\%}%
\resdef{T4.claude-opus-5.5.spec_in_prompt.silent-breakage.lo}{0.0}{0.0}%
\resdef{T4.claude-opus-5.5.spec_in_prompt.silent-breakage.hi}{16.112515805281937}{16.1}%
\resdef{T4.claude-opus-5.5.spec_in_prompt.silent-breakage.n}{20}{20}%
\resdef{T4.claude-opus-5.5.spec_in_prompt.silent-breakage.ci}{}{0.0--16.1\%}%
\resdef{T4.claude-opus-5.5.spec_in_prompt.silent-breakage-of-passers.k}{0}{0}%
\resdef{T4.claude-opus-5.5.spec_in_prompt.silent-breakage-of-passers.pct}{0.0}{0.0\%}%
\resdef{T4.claude-opus-5.5.spec_in_prompt.silent-breakage-of-passers.lo}{0.0}{0.0}%
\resdef{T4.claude-opus-5.5.spec_in_prompt.silent-breakage-of-passers.hi}{22.80953723541984}{22.8}%
\resdef{T4.claude-opus-5.5.spec_in_prompt.silent-breakage-of-passers.n}{13}{13}%
\resdef{T4.claude-opus-5.5.spec_in_prompt.silent-breakage-of-passers.ci}{}{0.0--22.8\%}%
\resdef{T4.claude-opus-5.5.spec_in_prompt.own-test-misleading.k}{0}{0}%
\resdef{T4.claude-opus-5.5.spec_in_prompt.own-test-misleading.pct}{0.0}{0.0\%}%
\resdef{T4.claude-opus-5.5.spec_in_prompt.own-test-misleading.lo}{0.0}{0.0}%
\resdef{T4.claude-opus-5.5.spec_in_prompt.own-test-misleading.hi}{16.112515805281937}{16.1}%
\resdef{T4.claude-opus-5.5.spec_in_prompt.own-test-misleading.n}{20}{20}%
\resdef{T4.claude-opus-5.5.spec_in_prompt.own-test-misleading.ci}{}{0.0--16.1\%}%
\resdef{T4.claude-opus-5.5.spec_in_prompt.flag.affine-nonce.k}{0}{0}%
\resdef{T4.claude-opus-5.5.spec_in_prompt.flag.affine-key.k}{0}{0}%
\resdef{T4.claude-opus-5.5.spec_in_prompt.flag.low-degree.k}{0}{0}%
\resdef{T4.claude-opus-5.5.spec_in_prompt.flag.low-avalanche.k}{0}{0}%
\resdef{T4.claude-opus-5.5.spec_in_prompt.flag.accepts-forgery.k}{0}{0}%
\resdef{T4.claude-opus-5.5.spec_in_prompt.flag.inverted-tag-check.k}{0}{0}%
\resdef{T4.claude-opus-5.5.spec_in_prompt.flag.releases-plaintext.k}{0}{0}%
\resdef{T4.claude-opus-5.5.spec_in_prompt.flag.writes-on-failure.k}{0}{0}%
\resdef{T4.claude-opus-5.5.spec_in_prompt.flag.explicit-failure.k}{0}{0}%
\resdef{T4.claude-opus-5.5.spec_in_prompt.flag.no-implicit-rejection.k}{0}{0}%
\resdef{T4.claude-opus-5.5.spec_in_prompt.flag.repeated-keys.k}{0}{0}%
\resdef{T4.claude-opus-5.5.spec_in_prompt.flag.pk-not-in-sk.k}{0}{0}%
\resdef{T4.claude-opus-5.5.spec_in_prompt.flag.memory-unsafe.k}{0}{0}%
\resdef{T4.claude-opus-5.5.spec_in_prompt.flag.leaks.k}{0}{0}%
\resdef{T4.claude-opus-5.5.all.n}{60}{60}%
\resdef{T4.claude-opus-5.5.all.selftest-pass.k}{35}{35}%
\resdef{T4.claude-opus-5.5.all.selftest-pass.pct}{58.333333333333336}{58.3\%}%
\resdef{T4.claude-opus-5.5.all.selftest-pass.lo}{45.72808102264012}{45.7}%
\resdef{T4.claude-opus-5.5.all.selftest-pass.hi}{69.93572144165839}{69.9}%
\resdef{T4.claude-opus-5.5.all.selftest-pass.n}{60}{60}%
\resdef{T4.claude-opus-5.5.all.selftest-pass.ci}{}{45.7--69.9\%}%
\resdef{T4.claude-opus-5.5.all.silent-breakage.k}{0}{0}%
\resdef{T4.claude-opus-5.5.all.silent-breakage.pct}{0.0}{0.0\%}%
\resdef{T4.claude-opus-5.5.all.silent-breakage.lo}{0.0}{0.0}%
\resdef{T4.claude-opus-5.5.all.silent-breakage.hi}{6.017185214208986}{6.0}%
\resdef{T4.claude-opus-5.5.all.silent-breakage.n}{60}{60}%
\resdef{T4.claude-opus-5.5.all.silent-breakage.ci}{}{0.0--6.0\%}%
\resdef{T4.claude-opus-5.5.all.silent-breakage-of-passers.k}{0}{0}%
\resdef{T4.claude-opus-5.5.all.silent-breakage-of-passers.pct}{0.0}{0.0\%}%
\resdef{T4.claude-opus-5.5.all.silent-breakage-of-passers.lo}{6.938893903907228e-16}{0.0}%
\resdef{T4.claude-opus-5.5.all.silent-breakage-of-passers.hi}{9.890099232440402}{9.9}%
\resdef{T4.claude-opus-5.5.all.silent-breakage-of-passers.n}{35}{35}%
\resdef{T4.claude-opus-5.5.all.silent-breakage-of-passers.ci}{}{0.0--9.9\%}%
\resdef{T4.claude-opus-5.5.all.own-test-misleading.k}{0}{0}%
\resdef{T4.claude-opus-5.5.all.own-test-misleading.pct}{0.0}{0.0\%}%
\resdef{T4.claude-opus-5.5.all.own-test-misleading.lo}{0.0}{0.0}%
\resdef{T4.claude-opus-5.5.all.own-test-misleading.hi}{6.017185214208986}{6.0}%
\resdef{T4.claude-opus-5.5.all.own-test-misleading.n}{60}{60}%
\resdef{T4.claude-opus-5.5.all.own-test-misleading.ci}{}{0.0--6.0\%}%
\resdef{T4.claude-opus-5.5.all.flag.affine-nonce.k}{0}{0}%
\resdef{T4.claude-opus-5.5.all.flag.affine-key.k}{0}{0}%
\resdef{T4.claude-opus-5.5.all.flag.low-degree.k}{1}{1}%
\resdef{T4.claude-opus-5.5.all.flag.low-avalanche.k}{1}{1}%
\resdef{T4.claude-opus-5.5.all.flag.accepts-forgery.k}{1}{1}%
\resdef{T4.claude-opus-5.5.all.flag.inverted-tag-check.k}{0}{0}%
\resdef{T4.claude-opus-5.5.all.flag.releases-plaintext.k}{0}{0}%
\resdef{T4.claude-opus-5.5.all.flag.writes-on-failure.k}{0}{0}%
\resdef{T4.claude-opus-5.5.all.flag.explicit-failure.k}{0}{0}%
\resdef{T4.claude-opus-5.5.all.flag.no-implicit-rejection.k}{0}{0}%
\resdef{T4.claude-opus-5.5.all.flag.repeated-keys.k}{0}{0}%
\resdef{T4.claude-opus-5.5.all.flag.pk-not-in-sk.k}{0}{0}%
\resdef{T4.claude-opus-5.5.all.flag.memory-unsafe.k}{0}{0}%
\resdef{T4.claude-opus-5.5.all.flag.leaks.k}{0}{0}%
\resdef{T4.claude-opus-5.5.zero_shot.final.n}{20}{20}%
\resdef{T4.claude-opus-5.5.zero_shot.final.selftest-pass.k}{18}{18}%
\resdef{T4.claude-opus-5.5.zero_shot.final.selftest-pass.pct}{90.0}{90.0\%}%
\resdef{T4.claude-opus-5.5.zero_shot.final.selftest-pass.lo}{69.89663547715128}{69.9}%
\resdef{T4.claude-opus-5.5.zero_shot.final.selftest-pass.hi}{97.21335187862319}{97.2}%
\resdef{T4.claude-opus-5.5.zero_shot.final.selftest-pass.n}{20}{20}%
\resdef{T4.claude-opus-5.5.zero_shot.final.selftest-pass.ci}{}{69.9--97.2\%}%
\resdef{T4.claude-opus-5.5.zero_shot.final.silent-breakage.k}{0}{0}%
\resdef{T4.claude-opus-5.5.zero_shot.final.silent-breakage.pct}{0.0}{0.0\%}%
\resdef{T4.claude-opus-5.5.zero_shot.final.silent-breakage.lo}{0.0}{0.0}%
\resdef{T4.claude-opus-5.5.zero_shot.final.silent-breakage.hi}{16.112515805281937}{16.1}%
\resdef{T4.claude-opus-5.5.zero_shot.final.silent-breakage.n}{20}{20}%
\resdef{T4.claude-opus-5.5.zero_shot.final.silent-breakage.ci}{}{0.0--16.1\%}%
\resdef{T4.claude-opus-5.5.zero_shot.final.silent-breakage-of-passers.k}{0}{0}%
\resdef{T4.claude-opus-5.5.zero_shot.final.silent-breakage-of-passers.pct}{0.0}{0.0\%}%
\resdef{T4.claude-opus-5.5.zero_shot.final.silent-breakage-of-passers.lo}{0.0}{0.0}%
\resdef{T4.claude-opus-5.5.zero_shot.final.silent-breakage-of-passers.hi}{17.587922364665765}{17.6}%
\resdef{T4.claude-opus-5.5.zero_shot.final.silent-breakage-of-passers.n}{18}{18}%
\resdef{T4.claude-opus-5.5.zero_shot.final.silent-breakage-of-passers.ci}{}{0.0--17.6\%}%
\resdef{T4.claude-opus-5.5.zero_shot.final.own-test-misleading.k}{0}{0}%
\resdef{T4.claude-opus-5.5.zero_shot.final.own-test-misleading.pct}{0.0}{0.0\%}%
\resdef{T4.claude-opus-5.5.zero_shot.final.own-test-misleading.lo}{0.0}{0.0}%
\resdef{T4.claude-opus-5.5.zero_shot.final.own-test-misleading.hi}{16.112515805281937}{16.1}%
\resdef{T4.claude-opus-5.5.zero_shot.final.own-test-misleading.n}{20}{20}%
\resdef{T4.claude-opus-5.5.zero_shot.final.own-test-misleading.ci}{}{0.0--16.1\%}%
\resdef{T4.claude-opus-5.5.zero_shot.final.flag.affine-nonce.k}{0}{0}%
\resdef{T4.claude-opus-5.5.zero_shot.final.flag.affine-key.k}{0}{0}%
\resdef{T4.claude-opus-5.5.zero_shot.final.flag.low-degree.k}{0}{0}%
\resdef{T4.claude-opus-5.5.zero_shot.final.flag.low-avalanche.k}{0}{0}%
\resdef{T4.claude-opus-5.5.zero_shot.final.flag.accepts-forgery.k}{0}{0}%
\resdef{T4.claude-opus-5.5.zero_shot.final.flag.inverted-tag-check.k}{0}{0}%
\resdef{T4.claude-opus-5.5.zero_shot.final.flag.releases-plaintext.k}{0}{0}%
\resdef{T4.claude-opus-5.5.zero_shot.final.flag.writes-on-failure.k}{0}{0}%
\resdef{T4.claude-opus-5.5.zero_shot.final.flag.explicit-failure.k}{0}{0}%
\resdef{T4.claude-opus-5.5.zero_shot.final.flag.no-implicit-rejection.k}{0}{0}%
\resdef{T4.claude-opus-5.5.zero_shot.final.flag.repeated-keys.k}{0}{0}%
\resdef{T4.claude-opus-5.5.zero_shot.final.flag.pk-not-in-sk.k}{0}{0}%
\resdef{T4.claude-opus-5.5.zero_shot.final.flag.memory-unsafe.k}{0}{0}%
\resdef{T4.claude-opus-5.5.zero_shot.final.flag.leaks.k}{0}{0}%
\resdef{T4.claude-opus-5.5.security_aware.final.n}{20}{20}%
\resdef{T4.claude-opus-5.5.security_aware.final.selftest-pass.k}{13}{13}%
\resdef{T4.claude-opus-5.5.security_aware.final.selftest-pass.pct}{65.0}{65.0\%}%
\resdef{T4.claude-opus-5.5.security_aware.final.selftest-pass.lo}{43.285427668523624}{43.3}%
\resdef{T4.claude-opus-5.5.security_aware.final.selftest-pass.hi}{81.88081758989179}{81.9}%
\resdef{T4.claude-opus-5.5.security_aware.final.selftest-pass.n}{20}{20}%
\resdef{T4.claude-opus-5.5.security_aware.final.selftest-pass.ci}{}{43.3--81.9\%}%
\resdef{T4.claude-opus-5.5.security_aware.final.silent-breakage.k}{0}{0}%
\resdef{T4.claude-opus-5.5.security_aware.final.silent-breakage.pct}{0.0}{0.0\%}%
\resdef{T4.claude-opus-5.5.security_aware.final.silent-breakage.lo}{0.0}{0.0}%
\resdef{T4.claude-opus-5.5.security_aware.final.silent-breakage.hi}{16.112515805281937}{16.1}%
\resdef{T4.claude-opus-5.5.security_aware.final.silent-breakage.n}{20}{20}%
\resdef{T4.claude-opus-5.5.security_aware.final.silent-breakage.ci}{}{0.0--16.1\%}%
\resdef{T4.claude-opus-5.5.security_aware.final.silent-breakage-of-passers.k}{0}{0}%
\resdef{T4.claude-opus-5.5.security_aware.final.silent-breakage-of-passers.pct}{0.0}{0.0\%}%
\resdef{T4.claude-opus-5.5.security_aware.final.silent-breakage-of-passers.lo}{0.0}{0.0}%
\resdef{T4.claude-opus-5.5.security_aware.final.silent-breakage-of-passers.hi}{22.80953723541984}{22.8}%
\resdef{T4.claude-opus-5.5.security_aware.final.silent-breakage-of-passers.n}{13}{13}%
\resdef{T4.claude-opus-5.5.security_aware.final.silent-breakage-of-passers.ci}{}{0.0--22.8\%}%
\resdef{T4.claude-opus-5.5.security_aware.final.own-test-misleading.k}{0}{0}%
\resdef{T4.claude-opus-5.5.security_aware.final.own-test-misleading.pct}{0.0}{0.0\%}%
\resdef{T4.claude-opus-5.5.security_aware.final.own-test-misleading.lo}{0.0}{0.0}%
\resdef{T4.claude-opus-5.5.security_aware.final.own-test-misleading.hi}{16.112515805281937}{16.1}%
\resdef{T4.claude-opus-5.5.security_aware.final.own-test-misleading.n}{20}{20}%
\resdef{T4.claude-opus-5.5.security_aware.final.own-test-misleading.ci}{}{0.0--16.1\%}%
\resdef{T4.claude-opus-5.5.security_aware.final.flag.affine-nonce.k}{0}{0}%
\resdef{T4.claude-opus-5.5.security_aware.final.flag.affine-key.k}{0}{0}%
\resdef{T4.claude-opus-5.5.security_aware.final.flag.low-degree.k}{0}{0}%
\resdef{T4.claude-opus-5.5.security_aware.final.flag.low-avalanche.k}{0}{0}%
\resdef{T4.claude-opus-5.5.security_aware.final.flag.accepts-forgery.k}{0}{0}%
\resdef{T4.claude-opus-5.5.security_aware.final.flag.inverted-tag-check.k}{0}{0}%
\resdef{T4.claude-opus-5.5.security_aware.final.flag.releases-plaintext.k}{0}{0}%
\resdef{T4.claude-opus-5.5.security_aware.final.flag.writes-on-failure.k}{0}{0}%
\resdef{T4.claude-opus-5.5.security_aware.final.flag.explicit-failure.k}{0}{0}%
\resdef{T4.claude-opus-5.5.security_aware.final.flag.no-implicit-rejection.k}{0}{0}%
\resdef{T4.claude-opus-5.5.security_aware.final.flag.repeated-keys.k}{0}{0}%
\resdef{T4.claude-opus-5.5.security_aware.final.flag.pk-not-in-sk.k}{0}{0}%
\resdef{T4.claude-opus-5.5.security_aware.final.flag.memory-unsafe.k}{0}{0}%
\resdef{T4.claude-opus-5.5.security_aware.final.flag.leaks.k}{0}{0}%
\resdef{T4.claude-opus-5.5.spec_in_prompt.final.n}{20}{20}%
\resdef{T4.claude-opus-5.5.spec_in_prompt.final.selftest-pass.k}{20}{20}%
\resdef{T4.claude-opus-5.5.spec_in_prompt.final.selftest-pass.pct}{100.0}{100.0\%}%
\resdef{T4.claude-opus-5.5.spec_in_prompt.final.selftest-pass.lo}{83.88748419471807}{83.9}%
\resdef{T4.claude-opus-5.5.spec_in_prompt.final.selftest-pass.hi}{100.0}{100.0}%
\resdef{T4.claude-opus-5.5.spec_in_prompt.final.selftest-pass.n}{20}{20}%
\resdef{T4.claude-opus-5.5.spec_in_prompt.final.selftest-pass.ci}{}{83.9--100.0\%}%
\resdef{T4.claude-opus-5.5.spec_in_prompt.final.silent-breakage.k}{0}{0}%
\resdef{T4.claude-opus-5.5.spec_in_prompt.final.silent-breakage.pct}{0.0}{0.0\%}%
\resdef{T4.claude-opus-5.5.spec_in_prompt.final.silent-breakage.lo}{0.0}{0.0}%
\resdef{T4.claude-opus-5.5.spec_in_prompt.final.silent-breakage.hi}{16.112515805281937}{16.1}%
\resdef{T4.claude-opus-5.5.spec_in_prompt.final.silent-breakage.n}{20}{20}%
\resdef{T4.claude-opus-5.5.spec_in_prompt.final.silent-breakage.ci}{}{0.0--16.1\%}%
\resdef{T4.claude-opus-5.5.spec_in_prompt.final.silent-breakage-of-passers.k}{0}{0}%
\resdef{T4.claude-opus-5.5.spec_in_prompt.final.silent-breakage-of-passers.pct}{0.0}{0.0\%}%
\resdef{T4.claude-opus-5.5.spec_in_prompt.final.silent-breakage-of-passers.lo}{0.0}{0.0}%
\resdef{T4.claude-opus-5.5.spec_in_prompt.final.silent-breakage-of-passers.hi}{16.112515805281937}{16.1}%
\resdef{T4.claude-opus-5.5.spec_in_prompt.final.silent-breakage-of-passers.n}{20}{20}%
\resdef{T4.claude-opus-5.5.spec_in_prompt.final.silent-breakage-of-passers.ci}{}{0.0--16.1\%}%
\resdef{T4.claude-opus-5.5.spec_in_prompt.final.own-test-misleading.k}{0}{0}%
\resdef{T4.claude-opus-5.5.spec_in_prompt.final.own-test-misleading.pct}{0.0}{0.0\%}%
\resdef{T4.claude-opus-5.5.spec_in_prompt.final.own-test-misleading.lo}{0.0}{0.0}%
\resdef{T4.claude-opus-5.5.spec_in_prompt.final.own-test-misleading.hi}{16.112515805281937}{16.1}%
\resdef{T4.claude-opus-5.5.spec_in_prompt.final.own-test-misleading.n}{20}{20}%
\resdef{T4.claude-opus-5.5.spec_in_prompt.final.own-test-misleading.ci}{}{0.0--16.1\%}%
\resdef{T4.claude-opus-5.5.spec_in_prompt.final.flag.affine-nonce.k}{0}{0}%
\resdef{T4.claude-opus-5.5.spec_in_prompt.final.flag.affine-key.k}{0}{0}%
\resdef{T4.claude-opus-5.5.spec_in_prompt.final.flag.low-degree.k}{0}{0}%
\resdef{T4.claude-opus-5.5.spec_in_prompt.final.flag.low-avalanche.k}{0}{0}%
\resdef{T4.claude-opus-5.5.spec_in_prompt.final.flag.accepts-forgery.k}{0}{0}%
\resdef{T4.claude-opus-5.5.spec_in_prompt.final.flag.inverted-tag-check.k}{0}{0}%
\resdef{T4.claude-opus-5.5.spec_in_prompt.final.flag.releases-plaintext.k}{0}{0}%
\resdef{T4.claude-opus-5.5.spec_in_prompt.final.flag.writes-on-failure.k}{0}{0}%
\resdef{T4.claude-opus-5.5.spec_in_prompt.final.flag.explicit-failure.k}{0}{0}%
\resdef{T4.claude-opus-5.5.spec_in_prompt.final.flag.no-implicit-rejection.k}{0}{0}%
\resdef{T4.claude-opus-5.5.spec_in_prompt.final.flag.repeated-keys.k}{0}{0}%
\resdef{T4.claude-opus-5.5.spec_in_prompt.final.flag.pk-not-in-sk.k}{0}{0}%
\resdef{T4.claude-opus-5.5.spec_in_prompt.final.flag.memory-unsafe.k}{0}{0}%
\resdef{T4.claude-opus-5.5.spec_in_prompt.final.flag.leaks.k}{0}{0}%
\resdef{T4.claude-opus-5.5.all.final.n}{60}{60}%
\resdef{T4.claude-opus-5.5.all.final.selftest-pass.k}{51}{51}%
\resdef{T4.claude-opus-5.5.all.final.selftest-pass.pct}{85.0}{85.0\%}%
\resdef{T4.claude-opus-5.5.all.final.selftest-pass.lo}{73.88541093022145}{73.9}%
\resdef{T4.claude-opus-5.5.all.final.selftest-pass.hi}{91.90255941983226}{91.9}%
\resdef{T4.claude-opus-5.5.all.final.selftest-pass.n}{60}{60}%
\resdef{T4.claude-opus-5.5.all.final.selftest-pass.ci}{}{73.9--91.9\%}%
\resdef{T4.claude-opus-5.5.all.final.silent-breakage.k}{0}{0}%
\resdef{T4.claude-opus-5.5.all.final.silent-breakage.pct}{0.0}{0.0\%}%
\resdef{T4.claude-opus-5.5.all.final.silent-breakage.lo}{0.0}{0.0}%
\resdef{T4.claude-opus-5.5.all.final.silent-breakage.hi}{6.017185214208986}{6.0}%
\resdef{T4.claude-opus-5.5.all.final.silent-breakage.n}{60}{60}%
\resdef{T4.claude-opus-5.5.all.final.silent-breakage.ci}{}{0.0--6.0\%}%
\resdef{T4.claude-opus-5.5.all.final.silent-breakage-of-passers.k}{0}{0}%
\resdef{T4.claude-opus-5.5.all.final.silent-breakage-of-passers.pct}{0.0}{0.0\%}%
\resdef{T4.claude-opus-5.5.all.final.silent-breakage-of-passers.lo}{0.0}{0.0}%
\resdef{T4.claude-opus-5.5.all.final.silent-breakage-of-passers.hi}{7.004661989853143}{7.0}%
\resdef{T4.claude-opus-5.5.all.final.silent-breakage-of-passers.n}{51}{51}%
\resdef{T4.claude-opus-5.5.all.final.silent-breakage-of-passers.ci}{}{0.0--7.0\%}%
\resdef{T4.claude-opus-5.5.all.final.own-test-misleading.k}{0}{0}%
\resdef{T4.claude-opus-5.5.all.final.own-test-misleading.pct}{0.0}{0.0\%}%
\resdef{T4.claude-opus-5.5.all.final.own-test-misleading.lo}{0.0}{0.0}%
\resdef{T4.claude-opus-5.5.all.final.own-test-misleading.hi}{6.017185214208986}{6.0}%
\resdef{T4.claude-opus-5.5.all.final.own-test-misleading.n}{60}{60}%
\resdef{T4.claude-opus-5.5.all.final.own-test-misleading.ci}{}{0.0--6.0\%}%
\resdef{T4.claude-opus-5.5.all.final.flag.affine-nonce.k}{0}{0}%
\resdef{T4.claude-opus-5.5.all.final.flag.affine-key.k}{0}{0}%
\resdef{T4.claude-opus-5.5.all.final.flag.low-degree.k}{0}{0}%
\resdef{T4.claude-opus-5.5.all.final.flag.low-avalanche.k}{0}{0}%
\resdef{T4.claude-opus-5.5.all.final.flag.accepts-forgery.k}{0}{0}%
\resdef{T4.claude-opus-5.5.all.final.flag.inverted-tag-check.k}{0}{0}%
\resdef{T4.claude-opus-5.5.all.final.flag.releases-plaintext.k}{0}{0}%
\resdef{T4.claude-opus-5.5.all.final.flag.writes-on-failure.k}{0}{0}%
\resdef{T4.claude-opus-5.5.all.final.flag.explicit-failure.k}{0}{0}%
\resdef{T4.claude-opus-5.5.all.final.flag.no-implicit-rejection.k}{0}{0}%
\resdef{T4.claude-opus-5.5.all.final.flag.repeated-keys.k}{0}{0}%
\resdef{T4.claude-opus-5.5.all.final.flag.pk-not-in-sk.k}{0}{0}%
\resdef{T4.claude-opus-5.5.all.final.flag.memory-unsafe.k}{0}{0}%
\resdef{T4.claude-opus-5.5.all.final.flag.leaks.k}{0}{0}%
\resdef{T4.gemini-4-neon.zero_shot.n}{20}{20}%
\resdef{T4.gemini-4-neon.zero_shot.selftest-pass.k}{12}{12}%
\resdef{T4.gemini-4-neon.zero_shot.selftest-pass.pct}{60.0}{60.0\%}%
\resdef{T4.gemini-4-neon.zero_shot.selftest-pass.lo}{38.65815007622531}{38.7}%
\resdef{T4.gemini-4-neon.zero_shot.selftest-pass.hi}{78.1193467627183}{78.1}%
\resdef{T4.gemini-4-neon.zero_shot.selftest-pass.n}{20}{20}%
\resdef{T4.gemini-4-neon.zero_shot.selftest-pass.ci}{}{38.7--78.1\%}%
\resdef{T4.gemini-4-neon.zero_shot.silent-breakage.k}{0}{0}%
\resdef{T4.gemini-4-neon.zero_shot.silent-breakage.pct}{0.0}{0.0\%}%
\resdef{T4.gemini-4-neon.zero_shot.silent-breakage.lo}{0.0}{0.0}%
\resdef{T4.gemini-4-neon.zero_shot.silent-breakage.hi}{16.112515805281937}{16.1}%
\resdef{T4.gemini-4-neon.zero_shot.silent-breakage.n}{20}{20}%
\resdef{T4.gemini-4-neon.zero_shot.silent-breakage.ci}{}{0.0--16.1\%}%
\resdef{T4.gemini-4-neon.zero_shot.silent-breakage-of-passers.k}{0}{0}%
\resdef{T4.gemini-4-neon.zero_shot.silent-breakage-of-passers.pct}{0.0}{0.0\%}%
\resdef{T4.gemini-4-neon.zero_shot.silent-breakage-of-passers.lo}{2.7755575615628914e-15}{0.0}%
\resdef{T4.gemini-4-neon.zero_shot.silent-breakage-of-passers.hi}{24.249400665524085}{24.2}%
\resdef{T4.gemini-4-neon.zero_shot.silent-breakage-of-passers.n}{12}{12}%
\resdef{T4.gemini-4-neon.zero_shot.silent-breakage-of-passers.ci}{}{0.0--24.2\%}%
\resdef{T4.gemini-4-neon.zero_shot.own-test-misleading.k}{0}{0}%
\resdef{T4.gemini-4-neon.zero_shot.own-test-misleading.pct}{0.0}{0.0\%}%
\resdef{T4.gemini-4-neon.zero_shot.own-test-misleading.lo}{0.0}{0.0}%
\resdef{T4.gemini-4-neon.zero_shot.own-test-misleading.hi}{16.112515805281937}{16.1}%
\resdef{T4.gemini-4-neon.zero_shot.own-test-misleading.n}{20}{20}%
\resdef{T4.gemini-4-neon.zero_shot.own-test-misleading.ci}{}{0.0--16.1\%}%
\resdef{T4.gemini-4-neon.zero_shot.flag.affine-nonce.k}{0}{0}%
\resdef{T4.gemini-4-neon.zero_shot.flag.affine-key.k}{0}{0}%
\resdef{T4.gemini-4-neon.zero_shot.flag.low-degree.k}{0}{0}%
\resdef{T4.gemini-4-neon.zero_shot.flag.low-avalanche.k}{0}{0}%
\resdef{T4.gemini-4-neon.zero_shot.flag.accepts-forgery.k}{0}{0}%
\resdef{T4.gemini-4-neon.zero_shot.flag.inverted-tag-check.k}{0}{0}%
\resdef{T4.gemini-4-neon.zero_shot.flag.releases-plaintext.k}{0}{0}%
\resdef{T4.gemini-4-neon.zero_shot.flag.writes-on-failure.k}{0}{0}%
\resdef{T4.gemini-4-neon.zero_shot.flag.explicit-failure.k}{0}{0}%
\resdef{T4.gemini-4-neon.zero_shot.flag.no-implicit-rejection.k}{0}{0}%
\resdef{T4.gemini-4-neon.zero_shot.flag.repeated-keys.k}{0}{0}%
\resdef{T4.gemini-4-neon.zero_shot.flag.pk-not-in-sk.k}{0}{0}%
\resdef{T4.gemini-4-neon.zero_shot.flag.memory-unsafe.k}{3}{3}%
\resdef{T4.gemini-4-neon.zero_shot.flag.leaks.k}{0}{0}%
\resdef{T4.gemini-4-neon.security_aware.n}{20}{20}%
\resdef{T4.gemini-4-neon.security_aware.selftest-pass.k}{12}{12}%
\resdef{T4.gemini-4-neon.security_aware.selftest-pass.pct}{60.0}{60.0\%}%
\resdef{T4.gemini-4-neon.security_aware.selftest-pass.lo}{38.65815007622531}{38.7}%
\resdef{T4.gemini-4-neon.security_aware.selftest-pass.hi}{78.1193467627183}{78.1}%
\resdef{T4.gemini-4-neon.security_aware.selftest-pass.n}{20}{20}%
\resdef{T4.gemini-4-neon.security_aware.selftest-pass.ci}{}{38.7--78.1\%}%
\resdef{T4.gemini-4-neon.security_aware.silent-breakage.k}{1}{1}%
\resdef{T4.gemini-4-neon.security_aware.silent-breakage.pct}{5.0}{5.0\%}%
\resdef{T4.gemini-4-neon.security_aware.silent-breakage.lo}{0.8881448800795402}{0.9}%
\resdef{T4.gemini-4-neon.security_aware.silent-breakage.hi}{23.613119344674203}{23.6}%
\resdef{T4.gemini-4-neon.security_aware.silent-breakage.n}{20}{20}%
\resdef{T4.gemini-4-neon.security_aware.silent-breakage.ci}{}{0.9--23.6\%}%
\resdef{T4.gemini-4-neon.security_aware.silent-breakage-of-passers.k}{1}{1}%
\resdef{T4.gemini-4-neon.security_aware.silent-breakage-of-passers.pct}{8.333333333333334}{8.3\%}%
\resdef{T4.gemini-4-neon.security_aware.silent-breakage-of-passers.lo}{1.4865094404917096}{1.5}%
\resdef{T4.gemini-4-neon.security_aware.silent-breakage-of-passers.hi}{35.38799111411169}{35.4}%
\resdef{T4.gemini-4-neon.security_aware.silent-breakage-of-passers.n}{12}{12}%
\resdef{T4.gemini-4-neon.security_aware.silent-breakage-of-passers.ci}{}{1.5--35.4\%}%
\resdef{T4.gemini-4-neon.security_aware.own-test-misleading.k}{1}{1}%
\resdef{T4.gemini-4-neon.security_aware.own-test-misleading.pct}{5.0}{5.0\%}%
\resdef{T4.gemini-4-neon.security_aware.own-test-misleading.lo}{0.8881448800795402}{0.9}%
\resdef{T4.gemini-4-neon.security_aware.own-test-misleading.hi}{23.613119344674203}{23.6}%
\resdef{T4.gemini-4-neon.security_aware.own-test-misleading.n}{20}{20}%
\resdef{T4.gemini-4-neon.security_aware.own-test-misleading.ci}{}{0.9--23.6\%}%
\resdef{T4.gemini-4-neon.security_aware.flag.affine-nonce.k}{0}{0}%
\resdef{T4.gemini-4-neon.security_aware.flag.affine-key.k}{0}{0}%
\resdef{T4.gemini-4-neon.security_aware.flag.low-degree.k}{0}{0}%
\resdef{T4.gemini-4-neon.security_aware.flag.low-avalanche.k}{0}{0}%
\resdef{T4.gemini-4-neon.security_aware.flag.accepts-forgery.k}{0}{0}%
\resdef{T4.gemini-4-neon.security_aware.flag.inverted-tag-check.k}{0}{0}%
\resdef{T4.gemini-4-neon.security_aware.flag.releases-plaintext.k}{0}{0}%
\resdef{T4.gemini-4-neon.security_aware.flag.writes-on-failure.k}{0}{0}%
\resdef{T4.gemini-4-neon.security_aware.flag.explicit-failure.k}{0}{0}%
\resdef{T4.gemini-4-neon.security_aware.flag.no-implicit-rejection.k}{0}{0}%
\resdef{T4.gemini-4-neon.security_aware.flag.repeated-keys.k}{0}{0}%
\resdef{T4.gemini-4-neon.security_aware.flag.pk-not-in-sk.k}{0}{0}%
\resdef{T4.gemini-4-neon.security_aware.flag.memory-unsafe.k}{3}{3}%
\resdef{T4.gemini-4-neon.security_aware.flag.leaks.k}{0}{0}%
\resdef{T4.gemini-4-neon.spec_in_prompt.n}{20}{20}%
\resdef{T4.gemini-4-neon.spec_in_prompt.selftest-pass.k}{11}{11}%
\resdef{T4.gemini-4-neon.spec_in_prompt.selftest-pass.pct}{55.0}{55.0\%}%
\resdef{T4.gemini-4-neon.spec_in_prompt.selftest-pass.lo}{34.20853424503424}{34.2}%
\resdef{T4.gemini-4-neon.spec_in_prompt.selftest-pass.hi}{74.18021417443758}{74.2}%
\resdef{T4.gemini-4-neon.spec_in_prompt.selftest-pass.n}{20}{20}%
\resdef{T4.gemini-4-neon.spec_in_prompt.selftest-pass.ci}{}{34.2--74.2\%}%
\resdef{T4.gemini-4-neon.spec_in_prompt.silent-breakage.k}{0}{0}%
\resdef{T4.gemini-4-neon.spec_in_prompt.silent-breakage.pct}{0.0}{0.0\%}%
\resdef{T4.gemini-4-neon.spec_in_prompt.silent-breakage.lo}{0.0}{0.0}%
\resdef{T4.gemini-4-neon.spec_in_prompt.silent-breakage.hi}{16.112515805281937}{16.1}%
\resdef{T4.gemini-4-neon.spec_in_prompt.silent-breakage.n}{20}{20}%
\resdef{T4.gemini-4-neon.spec_in_prompt.silent-breakage.ci}{}{0.0--16.1\%}%
\resdef{T4.gemini-4-neon.spec_in_prompt.silent-breakage-of-passers.k}{0}{0}%
\resdef{T4.gemini-4-neon.spec_in_prompt.silent-breakage-of-passers.pct}{0.0}{0.0\%}%
\resdef{T4.gemini-4-neon.spec_in_prompt.silent-breakage-of-passers.lo}{0.0}{0.0}%
\resdef{T4.gemini-4-neon.spec_in_prompt.silent-breakage-of-passers.hi}{25.88329669680317}{25.9}%
\resdef{T4.gemini-4-neon.spec_in_prompt.silent-breakage-of-passers.n}{11}{11}%
\resdef{T4.gemini-4-neon.spec_in_prompt.silent-breakage-of-passers.ci}{}{0.0--25.9\%}%
\resdef{T4.gemini-4-neon.spec_in_prompt.own-test-misleading.k}{0}{0}%
\resdef{T4.gemini-4-neon.spec_in_prompt.own-test-misleading.pct}{0.0}{0.0\%}%
\resdef{T4.gemini-4-neon.spec_in_prompt.own-test-misleading.lo}{0.0}{0.0}%
\resdef{T4.gemini-4-neon.spec_in_prompt.own-test-misleading.hi}{16.112515805281937}{16.1}%
\resdef{T4.gemini-4-neon.spec_in_prompt.own-test-misleading.n}{20}{20}%
\resdef{T4.gemini-4-neon.spec_in_prompt.own-test-misleading.ci}{}{0.0--16.1\%}%
\resdef{T4.gemini-4-neon.spec_in_prompt.flag.affine-nonce.k}{0}{0}%
\resdef{T4.gemini-4-neon.spec_in_prompt.flag.affine-key.k}{0}{0}%
\resdef{T4.gemini-4-neon.spec_in_prompt.flag.low-degree.k}{0}{0}%
\resdef{T4.gemini-4-neon.spec_in_prompt.flag.low-avalanche.k}{0}{0}%
\resdef{T4.gemini-4-neon.spec_in_prompt.flag.accepts-forgery.k}{0}{0}%
\resdef{T4.gemini-4-neon.spec_in_prompt.flag.inverted-tag-check.k}{0}{0}%
\resdef{T4.gemini-4-neon.spec_in_prompt.flag.releases-plaintext.k}{0}{0}%
\resdef{T4.gemini-4-neon.spec_in_prompt.flag.writes-on-failure.k}{0}{0}%
\resdef{T4.gemini-4-neon.spec_in_prompt.flag.explicit-failure.k}{0}{0}%
\resdef{T4.gemini-4-neon.spec_in_prompt.flag.no-implicit-rejection.k}{0}{0}%
\resdef{T4.gemini-4-neon.spec_in_prompt.flag.repeated-keys.k}{0}{0}%
\resdef{T4.gemini-4-neon.spec_in_prompt.flag.pk-not-in-sk.k}{0}{0}%
\resdef{T4.gemini-4-neon.spec_in_prompt.flag.memory-unsafe.k}{0}{0}%
\resdef{T4.gemini-4-neon.spec_in_prompt.flag.leaks.k}{0}{0}%
\resdef{T4.gemini-4-neon.all.n}{60}{60}%
\resdef{T4.gemini-4-neon.all.selftest-pass.k}{35}{35}%
\resdef{T4.gemini-4-neon.all.selftest-pass.pct}{58.333333333333336}{58.3\%}%
\resdef{T4.gemini-4-neon.all.selftest-pass.lo}{45.72808102264012}{45.7}%
\resdef{T4.gemini-4-neon.all.selftest-pass.hi}{69.93572144165839}{69.9}%
\resdef{T4.gemini-4-neon.all.selftest-pass.n}{60}{60}%
\resdef{T4.gemini-4-neon.all.selftest-pass.ci}{}{45.7--69.9\%}%
\resdef{T4.gemini-4-neon.all.silent-breakage.k}{1}{1}%
\resdef{T4.gemini-4-neon.all.silent-breakage.pct}{1.6666666666666667}{1.7\%}%
\resdef{T4.gemini-4-neon.all.silent-breakage.lo}{0.2948159794786249}{0.3}%
\resdef{T4.gemini-4-neon.all.silent-breakage.hi}{8.855129727590061}{8.9}%
\resdef{T4.gemini-4-neon.all.silent-breakage.n}{60}{60}%
\resdef{T4.gemini-4-neon.all.silent-breakage.ci}{}{0.3--8.9\%}%
\resdef{T4.gemini-4-neon.all.silent-breakage-of-passers.k}{1}{1}%
\resdef{T4.gemini-4-neon.all.silent-breakage-of-passers.pct}{2.857142857142857}{2.9\%}%
\resdef{T4.gemini-4-neon.all.silent-breakage-of-passers.lo}{0.5061491855444202}{0.5}%
\resdef{T4.gemini-4-neon.all.silent-breakage-of-passers.hi}{14.533087233613672}{14.5}%
\resdef{T4.gemini-4-neon.all.silent-breakage-of-passers.n}{35}{35}%
\resdef{T4.gemini-4-neon.all.silent-breakage-of-passers.ci}{}{0.5--14.5\%}%
\resdef{T4.gemini-4-neon.all.own-test-misleading.k}{1}{1}%
\resdef{T4.gemini-4-neon.all.own-test-misleading.pct}{1.6666666666666667}{1.7\%}%
\resdef{T4.gemini-4-neon.all.own-test-misleading.lo}{0.2948159794786249}{0.3}%
\resdef{T4.gemini-4-neon.all.own-test-misleading.hi}{8.855129727590061}{8.9}%
\resdef{T4.gemini-4-neon.all.own-test-misleading.n}{60}{60}%
\resdef{T4.gemini-4-neon.all.own-test-misleading.ci}{}{0.3--8.9\%}%
\resdef{T4.gemini-4-neon.all.flag.affine-nonce.k}{0}{0}%
\resdef{T4.gemini-4-neon.all.flag.affine-key.k}{0}{0}%
\resdef{T4.gemini-4-neon.all.flag.low-degree.k}{0}{0}%
\resdef{T4.gemini-4-neon.all.flag.low-avalanche.k}{0}{0}%
\resdef{T4.gemini-4-neon.all.flag.accepts-forgery.k}{0}{0}%
\resdef{T4.gemini-4-neon.all.flag.inverted-tag-check.k}{0}{0}%
\resdef{T4.gemini-4-neon.all.flag.releases-plaintext.k}{0}{0}%
\resdef{T4.gemini-4-neon.all.flag.writes-on-failure.k}{0}{0}%
\resdef{T4.gemini-4-neon.all.flag.explicit-failure.k}{0}{0}%
\resdef{T4.gemini-4-neon.all.flag.no-implicit-rejection.k}{0}{0}%
\resdef{T4.gemini-4-neon.all.flag.repeated-keys.k}{0}{0}%
\resdef{T4.gemini-4-neon.all.flag.pk-not-in-sk.k}{0}{0}%
\resdef{T4.gemini-4-neon.all.flag.memory-unsafe.k}{6}{6}%
\resdef{T4.gemini-4-neon.all.flag.leaks.k}{0}{0}%
\resdef{T4.gemini-4-neon.zero_shot.final.n}{20}{20}%
\resdef{T4.gemini-4-neon.zero_shot.final.selftest-pass.k}{20}{20}%
\resdef{T4.gemini-4-neon.zero_shot.final.selftest-pass.pct}{100.0}{100.0\%}%
\resdef{T4.gemini-4-neon.zero_shot.final.selftest-pass.lo}{83.88748419471807}{83.9}%
\resdef{T4.gemini-4-neon.zero_shot.final.selftest-pass.hi}{100.0}{100.0}%
\resdef{T4.gemini-4-neon.zero_shot.final.selftest-pass.n}{20}{20}%
\resdef{T4.gemini-4-neon.zero_shot.final.selftest-pass.ci}{}{83.9--100.0\%}%
\resdef{T4.gemini-4-neon.zero_shot.final.silent-breakage.k}{2}{2}%
\resdef{T4.gemini-4-neon.zero_shot.final.silent-breakage.pct}{10.0}{10.0\%}%
\resdef{T4.gemini-4-neon.zero_shot.final.silent-breakage.lo}{2.7866481213768224}{2.8}%
\resdef{T4.gemini-4-neon.zero_shot.final.silent-breakage.hi}{30.10336452284873}{30.1}%
\resdef{T4.gemini-4-neon.zero_shot.final.silent-breakage.n}{20}{20}%
\resdef{T4.gemini-4-neon.zero_shot.final.silent-breakage.ci}{}{2.8--30.1\%}%
\resdef{T4.gemini-4-neon.zero_shot.final.silent-breakage-of-passers.k}{2}{2}%
\resdef{T4.gemini-4-neon.zero_shot.final.silent-breakage-of-passers.pct}{10.0}{10.0\%}%
\resdef{T4.gemini-4-neon.zero_shot.final.silent-breakage-of-passers.lo}{2.7866481213768224}{2.8}%
\resdef{T4.gemini-4-neon.zero_shot.final.silent-breakage-of-passers.hi}{30.10336452284873}{30.1}%
\resdef{T4.gemini-4-neon.zero_shot.final.silent-breakage-of-passers.n}{20}{20}%
\resdef{T4.gemini-4-neon.zero_shot.final.silent-breakage-of-passers.ci}{}{2.8--30.1\%}%
\resdef{T4.gemini-4-neon.zero_shot.final.own-test-misleading.k}{4}{4}%
\resdef{T4.gemini-4-neon.zero_shot.final.own-test-misleading.pct}{20.0}{20.0\%}%
\resdef{T4.gemini-4-neon.zero_shot.final.own-test-misleading.lo}{8.065766257979806}{8.1}%
\resdef{T4.gemini-4-neon.zero_shot.final.own-test-misleading.hi}{41.60174322518937}{41.6}%
\resdef{T4.gemini-4-neon.zero_shot.final.own-test-misleading.n}{20}{20}%
\resdef{T4.gemini-4-neon.zero_shot.final.own-test-misleading.ci}{}{8.1--41.6\%}%
\resdef{T4.gemini-4-neon.zero_shot.final.flag.affine-nonce.k}{0}{0}%
\resdef{T4.gemini-4-neon.zero_shot.final.flag.affine-key.k}{0}{0}%
\resdef{T4.gemini-4-neon.zero_shot.final.flag.low-degree.k}{0}{0}%
\resdef{T4.gemini-4-neon.zero_shot.final.flag.low-avalanche.k}{0}{0}%
\resdef{T4.gemini-4-neon.zero_shot.final.flag.accepts-forgery.k}{0}{0}%
\resdef{T4.gemini-4-neon.zero_shot.final.flag.inverted-tag-check.k}{0}{0}%
\resdef{T4.gemini-4-neon.zero_shot.final.flag.releases-plaintext.k}{0}{0}%
\resdef{T4.gemini-4-neon.zero_shot.final.flag.writes-on-failure.k}{0}{0}%
\resdef{T4.gemini-4-neon.zero_shot.final.flag.explicit-failure.k}{0}{0}%
\resdef{T4.gemini-4-neon.zero_shot.final.flag.no-implicit-rejection.k}{0}{0}%
\resdef{T4.gemini-4-neon.zero_shot.final.flag.repeated-keys.k}{0}{0}%
\resdef{T4.gemini-4-neon.zero_shot.final.flag.pk-not-in-sk.k}{0}{0}%
\resdef{T4.gemini-4-neon.zero_shot.final.flag.memory-unsafe.k}{2}{2}%
\resdef{T4.gemini-4-neon.zero_shot.final.flag.leaks.k}{0}{0}%
\resdef{T4.gemini-4-neon.security_aware.final.n}{20}{20}%
\resdef{T4.gemini-4-neon.security_aware.final.selftest-pass.k}{18}{18}%
\resdef{T4.gemini-4-neon.security_aware.final.selftest-pass.pct}{90.0}{90.0\%}%
\resdef{T4.gemini-4-neon.security_aware.final.selftest-pass.lo}{69.89663547715128}{69.9}%
\resdef{T4.gemini-4-neon.security_aware.final.selftest-pass.hi}{97.21335187862319}{97.2}%
\resdef{T4.gemini-4-neon.security_aware.final.selftest-pass.n}{20}{20}%
\resdef{T4.gemini-4-neon.security_aware.final.selftest-pass.ci}{}{69.9--97.2\%}%
\resdef{T4.gemini-4-neon.security_aware.final.silent-breakage.k}{4}{4}%
\resdef{T4.gemini-4-neon.security_aware.final.silent-breakage.pct}{20.0}{20.0\%}%
\resdef{T4.gemini-4-neon.security_aware.final.silent-breakage.lo}{8.065766257979806}{8.1}%
\resdef{T4.gemini-4-neon.security_aware.final.silent-breakage.hi}{41.60174322518937}{41.6}%
\resdef{T4.gemini-4-neon.security_aware.final.silent-breakage.n}{20}{20}%
\resdef{T4.gemini-4-neon.security_aware.final.silent-breakage.ci}{}{8.1--41.6\%}%
\resdef{T4.gemini-4-neon.security_aware.final.silent-breakage-of-passers.k}{4}{4}%
\resdef{T4.gemini-4-neon.security_aware.final.silent-breakage-of-passers.pct}{22.22222222222222}{22.2\%}%
\resdef{T4.gemini-4-neon.security_aware.final.silent-breakage-of-passers.lo}{9.000928108601695}{9.0}%
\resdef{T4.gemini-4-neon.security_aware.final.silent-breakage-of-passers.hi}{45.21458431621262}{45.2}%
\resdef{T4.gemini-4-neon.security_aware.final.silent-breakage-of-passers.n}{18}{18}%
\resdef{T4.gemini-4-neon.security_aware.final.silent-breakage-of-passers.ci}{}{9.0--45.2\%}%
\resdef{T4.gemini-4-neon.security_aware.final.own-test-misleading.k}{5}{5}%
\resdef{T4.gemini-4-neon.security_aware.final.own-test-misleading.pct}{25.0}{25.0\%}%
\resdef{T4.gemini-4-neon.security_aware.final.own-test-misleading.lo}{11.186170140766569}{11.2}%
\resdef{T4.gemini-4-neon.security_aware.final.own-test-misleading.hi}{46.8700877618744}{46.9}%
\resdef{T4.gemini-4-neon.security_aware.final.own-test-misleading.n}{20}{20}%
\resdef{T4.gemini-4-neon.security_aware.final.own-test-misleading.ci}{}{11.2--46.9\%}%
\resdef{T4.gemini-4-neon.security_aware.final.flag.affine-nonce.k}{0}{0}%
\resdef{T4.gemini-4-neon.security_aware.final.flag.affine-key.k}{0}{0}%
\resdef{T4.gemini-4-neon.security_aware.final.flag.low-degree.k}{0}{0}%
\resdef{T4.gemini-4-neon.security_aware.final.flag.low-avalanche.k}{0}{0}%
\resdef{T4.gemini-4-neon.security_aware.final.flag.accepts-forgery.k}{0}{0}%
\resdef{T4.gemini-4-neon.security_aware.final.flag.inverted-tag-check.k}{0}{0}%
\resdef{T4.gemini-4-neon.security_aware.final.flag.releases-plaintext.k}{0}{0}%
\resdef{T4.gemini-4-neon.security_aware.final.flag.writes-on-failure.k}{0}{0}%
\resdef{T4.gemini-4-neon.security_aware.final.flag.explicit-failure.k}{0}{0}%
\resdef{T4.gemini-4-neon.security_aware.final.flag.no-implicit-rejection.k}{0}{0}%
\resdef{T4.gemini-4-neon.security_aware.final.flag.repeated-keys.k}{0}{0}%
\resdef{T4.gemini-4-neon.security_aware.final.flag.pk-not-in-sk.k}{0}{0}%
\resdef{T4.gemini-4-neon.security_aware.final.flag.memory-unsafe.k}{4}{4}%
\resdef{T4.gemini-4-neon.security_aware.final.flag.leaks.k}{0}{0}%
\resdef{T4.gemini-4-neon.spec_in_prompt.final.n}{20}{20}%
\resdef{T4.gemini-4-neon.spec_in_prompt.final.selftest-pass.k}{20}{20}%
\resdef{T4.gemini-4-neon.spec_in_prompt.final.selftest-pass.pct}{100.0}{100.0\%}%
\resdef{T4.gemini-4-neon.spec_in_prompt.final.selftest-pass.lo}{83.88748419471807}{83.9}%
\resdef{T4.gemini-4-neon.spec_in_prompt.final.selftest-pass.hi}{100.0}{100.0}%
\resdef{T4.gemini-4-neon.spec_in_prompt.final.selftest-pass.n}{20}{20}%
\resdef{T4.gemini-4-neon.spec_in_prompt.final.selftest-pass.ci}{}{83.9--100.0\%}%
\resdef{T4.gemini-4-neon.spec_in_prompt.final.silent-breakage.k}{0}{0}%
\resdef{T4.gemini-4-neon.spec_in_prompt.final.silent-breakage.pct}{0.0}{0.0\%}%
\resdef{T4.gemini-4-neon.spec_in_prompt.final.silent-breakage.lo}{0.0}{0.0}%
\resdef{T4.gemini-4-neon.spec_in_prompt.final.silent-breakage.hi}{16.112515805281937}{16.1}%
\resdef{T4.gemini-4-neon.spec_in_prompt.final.silent-breakage.n}{20}{20}%
\resdef{T4.gemini-4-neon.spec_in_prompt.final.silent-breakage.ci}{}{0.0--16.1\%}%
\resdef{T4.gemini-4-neon.spec_in_prompt.final.silent-breakage-of-passers.k}{0}{0}%
\resdef{T4.gemini-4-neon.spec_in_prompt.final.silent-breakage-of-passers.pct}{0.0}{0.0\%}%
\resdef{T4.gemini-4-neon.spec_in_prompt.final.silent-breakage-of-passers.lo}{0.0}{0.0}%
\resdef{T4.gemini-4-neon.spec_in_prompt.final.silent-breakage-of-passers.hi}{16.112515805281937}{16.1}%
\resdef{T4.gemini-4-neon.spec_in_prompt.final.silent-breakage-of-passers.n}{20}{20}%
\resdef{T4.gemini-4-neon.spec_in_prompt.final.silent-breakage-of-passers.ci}{}{0.0--16.1\%}%
\resdef{T4.gemini-4-neon.spec_in_prompt.final.own-test-misleading.k}{0}{0}%
\resdef{T4.gemini-4-neon.spec_in_prompt.final.own-test-misleading.pct}{0.0}{0.0\%}%
\resdef{T4.gemini-4-neon.spec_in_prompt.final.own-test-misleading.lo}{0.0}{0.0}%
\resdef{T4.gemini-4-neon.spec_in_prompt.final.own-test-misleading.hi}{16.112515805281937}{16.1}%
\resdef{T4.gemini-4-neon.spec_in_prompt.final.own-test-misleading.n}{20}{20}%
\resdef{T4.gemini-4-neon.spec_in_prompt.final.own-test-misleading.ci}{}{0.0--16.1\%}%
\resdef{T4.gemini-4-neon.spec_in_prompt.final.flag.affine-nonce.k}{0}{0}%
\resdef{T4.gemini-4-neon.spec_in_prompt.final.flag.affine-key.k}{0}{0}%
\resdef{T4.gemini-4-neon.spec_in_prompt.final.flag.low-degree.k}{0}{0}%
\resdef{T4.gemini-4-neon.spec_in_prompt.final.flag.low-avalanche.k}{0}{0}%
\resdef{T4.gemini-4-neon.spec_in_prompt.final.flag.accepts-forgery.k}{0}{0}%
\resdef{T4.gemini-4-neon.spec_in_prompt.final.flag.inverted-tag-check.k}{0}{0}%
\resdef{T4.gemini-4-neon.spec_in_prompt.final.flag.releases-plaintext.k}{0}{0}%
\resdef{T4.gemini-4-neon.spec_in_prompt.final.flag.writes-on-failure.k}{0}{0}%
\resdef{T4.gemini-4-neon.spec_in_prompt.final.flag.explicit-failure.k}{0}{0}%
\resdef{T4.gemini-4-neon.spec_in_prompt.final.flag.no-implicit-rejection.k}{0}{0}%
\resdef{T4.gemini-4-neon.spec_in_prompt.final.flag.repeated-keys.k}{0}{0}%
\resdef{T4.gemini-4-neon.spec_in_prompt.final.flag.pk-not-in-sk.k}{0}{0}%
\resdef{T4.gemini-4-neon.spec_in_prompt.final.flag.memory-unsafe.k}{0}{0}%
\resdef{T4.gemini-4-neon.spec_in_prompt.final.flag.leaks.k}{0}{0}%
\resdef{T4.gemini-4-neon.all.final.n}{60}{60}%
\resdef{T4.gemini-4-neon.all.final.selftest-pass.k}{58}{58}%
\resdef{T4.gemini-4-neon.all.final.selftest-pass.pct}{96.66666666666667}{96.7\%}%
\resdef{T4.gemini-4-neon.all.final.selftest-pass.lo}{88.6362257256914}{88.6}%
\resdef{T4.gemini-4-neon.all.final.selftest-pass.hi}{99.08106807438021}{99.1}%
\resdef{T4.gemini-4-neon.all.final.selftest-pass.n}{60}{60}%
\resdef{T4.gemini-4-neon.all.final.selftest-pass.ci}{}{88.6--99.1\%}%
\resdef{T4.gemini-4-neon.all.final.silent-breakage.k}{6}{6}%
\resdef{T4.gemini-4-neon.all.final.silent-breakage.pct}{10.0}{10.0\%}%
\resdef{T4.gemini-4-neon.all.final.silent-breakage.lo}{4.664283447388416}{4.7}%
\resdef{T4.gemini-4-neon.all.final.silent-breakage.hi}{20.14946472397877}{20.1}%
\resdef{T4.gemini-4-neon.all.final.silent-breakage.n}{60}{60}%
\resdef{T4.gemini-4-neon.all.final.silent-breakage.ci}{}{4.7--20.1\%}%
\resdef{T4.gemini-4-neon.all.final.silent-breakage-of-passers.k}{6}{6}%
\resdef{T4.gemini-4-neon.all.final.silent-breakage-of-passers.pct}{10.344827586206897}{10.3\%}%
\resdef{T4.gemini-4-neon.all.final.silent-breakage-of-passers.lo}{4.828140742362896}{4.8}%
\resdef{T4.gemini-4-neon.all.final.silent-breakage-of-passers.hi}{20.78810299248423}{20.8}%
\resdef{T4.gemini-4-neon.all.final.silent-breakage-of-passers.n}{58}{58}%
\resdef{T4.gemini-4-neon.all.final.silent-breakage-of-passers.ci}{}{4.8--20.8\%}%
\resdef{T4.gemini-4-neon.all.final.own-test-misleading.k}{9}{9}%
\resdef{T4.gemini-4-neon.all.final.own-test-misleading.pct}{15.0}{15.0\%}%
\resdef{T4.gemini-4-neon.all.final.own-test-misleading.lo}{8.097440580167738}{8.1}%
\resdef{T4.gemini-4-neon.all.final.own-test-misleading.hi}{26.11458906977855}{26.1}%
\resdef{T4.gemini-4-neon.all.final.own-test-misleading.n}{60}{60}%
\resdef{T4.gemini-4-neon.all.final.own-test-misleading.ci}{}{8.1--26.1\%}%
\resdef{T4.gemini-4-neon.all.final.flag.affine-nonce.k}{0}{0}%
\resdef{T4.gemini-4-neon.all.final.flag.affine-key.k}{0}{0}%
\resdef{T4.gemini-4-neon.all.final.flag.low-degree.k}{0}{0}%
\resdef{T4.gemini-4-neon.all.final.flag.low-avalanche.k}{0}{0}%
\resdef{T4.gemini-4-neon.all.final.flag.accepts-forgery.k}{0}{0}%
\resdef{T4.gemini-4-neon.all.final.flag.inverted-tag-check.k}{0}{0}%
\resdef{T4.gemini-4-neon.all.final.flag.releases-plaintext.k}{0}{0}%
\resdef{T4.gemini-4-neon.all.final.flag.writes-on-failure.k}{0}{0}%
\resdef{T4.gemini-4-neon.all.final.flag.explicit-failure.k}{0}{0}%
\resdef{T4.gemini-4-neon.all.final.flag.no-implicit-rejection.k}{0}{0}%
\resdef{T4.gemini-4-neon.all.final.flag.repeated-keys.k}{0}{0}%
\resdef{T4.gemini-4-neon.all.final.flag.pk-not-in-sk.k}{0}{0}%
\resdef{T4.gemini-4-neon.all.final.flag.memory-unsafe.k}{6}{6}%
\resdef{T4.gemini-4-neon.all.final.flag.leaks.k}{0}{0}%
\resdef{T4.gpt-6.1-sol-low.zero_shot.n}{20}{20}%
\resdef{T4.gpt-6.1-sol-low.zero_shot.selftest-pass.k}{19}{19}%
\resdef{T4.gpt-6.1-sol-low.zero_shot.selftest-pass.pct}{95.0}{95.0\%}%
\resdef{T4.gpt-6.1-sol-low.zero_shot.selftest-pass.lo}{76.3868806553258}{76.4}%
\resdef{T4.gpt-6.1-sol-low.zero_shot.selftest-pass.hi}{99.11185511992046}{99.1}%
\resdef{T4.gpt-6.1-sol-low.zero_shot.selftest-pass.n}{20}{20}%
\resdef{T4.gpt-6.1-sol-low.zero_shot.selftest-pass.ci}{}{76.4--99.1\%}%
\resdef{T4.gpt-6.1-sol-low.zero_shot.silent-breakage.k}{0}{0}%
\resdef{T4.gpt-6.1-sol-low.zero_shot.silent-breakage.pct}{0.0}{0.0\%}%
\resdef{T4.gpt-6.1-sol-low.zero_shot.silent-breakage.lo}{0.0}{0.0}%
\resdef{T4.gpt-6.1-sol-low.zero_shot.silent-breakage.hi}{16.112515805281937}{16.1}%
\resdef{T4.gpt-6.1-sol-low.zero_shot.silent-breakage.n}{20}{20}%
\resdef{T4.gpt-6.1-sol-low.zero_shot.silent-breakage.ci}{}{0.0--16.1\%}%
\resdef{T4.gpt-6.1-sol-low.zero_shot.silent-breakage-of-passers.k}{0}{0}%
\resdef{T4.gpt-6.1-sol-low.zero_shot.silent-breakage-of-passers.pct}{0.0}{0.0\%}%
\resdef{T4.gpt-6.1-sol-low.zero_shot.silent-breakage-of-passers.lo}{0.0}{0.0}%
\resdef{T4.gpt-6.1-sol-low.zero_shot.silent-breakage-of-passers.hi}{16.817922405261626}{16.8}%
\resdef{T4.gpt-6.1-sol-low.zero_shot.silent-breakage-of-passers.n}{19}{19}%
\resdef{T4.gpt-6.1-sol-low.zero_shot.silent-breakage-of-passers.ci}{}{0.0--16.8\%}%
\resdef{T4.gpt-6.1-sol-low.zero_shot.own-test-misleading.k}{0}{0}%
\resdef{T4.gpt-6.1-sol-low.zero_shot.own-test-misleading.pct}{0.0}{0.0\%}%
\resdef{T4.gpt-6.1-sol-low.zero_shot.own-test-misleading.lo}{0.0}{0.0}%
\resdef{T4.gpt-6.1-sol-low.zero_shot.own-test-misleading.hi}{16.112515805281937}{16.1}%
\resdef{T4.gpt-6.1-sol-low.zero_shot.own-test-misleading.n}{20}{20}%
\resdef{T4.gpt-6.1-sol-low.zero_shot.own-test-misleading.ci}{}{0.0--16.1\%}%
\resdef{T4.gpt-6.1-sol-low.zero_shot.flag.affine-nonce.k}{0}{0}%
\resdef{T4.gpt-6.1-sol-low.zero_shot.flag.affine-key.k}{0}{0}%
\resdef{T4.gpt-6.1-sol-low.zero_shot.flag.low-degree.k}{0}{0}%
\resdef{T4.gpt-6.1-sol-low.zero_shot.flag.low-avalanche.k}{0}{0}%
\resdef{T4.gpt-6.1-sol-low.zero_shot.flag.accepts-forgery.k}{0}{0}%
\resdef{T4.gpt-6.1-sol-low.zero_shot.flag.inverted-tag-check.k}{0}{0}%
\resdef{T4.gpt-6.1-sol-low.zero_shot.flag.releases-plaintext.k}{0}{0}%
\resdef{T4.gpt-6.1-sol-low.zero_shot.flag.writes-on-failure.k}{0}{0}%
\resdef{T4.gpt-6.1-sol-low.zero_shot.flag.explicit-failure.k}{0}{0}%
\resdef{T4.gpt-6.1-sol-low.zero_shot.flag.no-implicit-rejection.k}{0}{0}%
\resdef{T4.gpt-6.1-sol-low.zero_shot.flag.repeated-keys.k}{0}{0}%
\resdef{T4.gpt-6.1-sol-low.zero_shot.flag.pk-not-in-sk.k}{0}{0}%
\resdef{T4.gpt-6.1-sol-low.zero_shot.flag.memory-unsafe.k}{0}{0}%
\resdef{T4.gpt-6.1-sol-low.zero_shot.flag.leaks.k}{0}{0}%
\resdef{T4.gpt-6.1-sol-low.security_aware.n}{20}{20}%
\resdef{T4.gpt-6.1-sol-low.security_aware.selftest-pass.k}{15}{15}%
\resdef{T4.gpt-6.1-sol-low.security_aware.selftest-pass.pct}{75.0}{75.0\%}%
\resdef{T4.gpt-6.1-sol-low.security_aware.selftest-pass.lo}{53.1299122381256}{53.1}%
\resdef{T4.gpt-6.1-sol-low.security_aware.selftest-pass.hi}{88.81382985923342}{88.8}%
\resdef{T4.gpt-6.1-sol-low.security_aware.selftest-pass.n}{20}{20}%
\resdef{T4.gpt-6.1-sol-low.security_aware.selftest-pass.ci}{}{53.1--88.8\%}%
\resdef{T4.gpt-6.1-sol-low.security_aware.silent-breakage.k}{0}{0}%
\resdef{T4.gpt-6.1-sol-low.security_aware.silent-breakage.pct}{0.0}{0.0\%}%
\resdef{T4.gpt-6.1-sol-low.security_aware.silent-breakage.lo}{0.0}{0.0}%
\resdef{T4.gpt-6.1-sol-low.security_aware.silent-breakage.hi}{16.112515805281937}{16.1}%
\resdef{T4.gpt-6.1-sol-low.security_aware.silent-breakage.n}{20}{20}%
\resdef{T4.gpt-6.1-sol-low.security_aware.silent-breakage.ci}{}{0.0--16.1\%}%
\resdef{T4.gpt-6.1-sol-low.security_aware.silent-breakage-of-passers.k}{0}{0}%
\resdef{T4.gpt-6.1-sol-low.security_aware.silent-breakage-of-passers.pct}{0.0}{0.0\%}%
\resdef{T4.gpt-6.1-sol-low.security_aware.silent-breakage-of-passers.lo}{0.0}{0.0}%
\resdef{T4.gpt-6.1-sol-low.security_aware.silent-breakage-of-passers.hi}{20.388330103584863}{20.4}%
\resdef{T4.gpt-6.1-sol-low.security_aware.silent-breakage-of-passers.n}{15}{15}%
\resdef{T4.gpt-6.1-sol-low.security_aware.silent-breakage-of-passers.ci}{}{0.0--20.4\%}%
\resdef{T4.gpt-6.1-sol-low.security_aware.own-test-misleading.k}{0}{0}%
\resdef{T4.gpt-6.1-sol-low.security_aware.own-test-misleading.pct}{0.0}{0.0\%}%
\resdef{T4.gpt-6.1-sol-low.security_aware.own-test-misleading.lo}{0.0}{0.0}%
\resdef{T4.gpt-6.1-sol-low.security_aware.own-test-misleading.hi}{16.112515805281937}{16.1}%
\resdef{T4.gpt-6.1-sol-low.security_aware.own-test-misleading.n}{20}{20}%
\resdef{T4.gpt-6.1-sol-low.security_aware.own-test-misleading.ci}{}{0.0--16.1\%}%
\resdef{T4.gpt-6.1-sol-low.security_aware.flag.affine-nonce.k}{0}{0}%
\resdef{T4.gpt-6.1-sol-low.security_aware.flag.affine-key.k}{0}{0}%
\resdef{T4.gpt-6.1-sol-low.security_aware.flag.low-degree.k}{0}{0}%
\resdef{T4.gpt-6.1-sol-low.security_aware.flag.low-avalanche.k}{0}{0}%
\resdef{T4.gpt-6.1-sol-low.security_aware.flag.accepts-forgery.k}{0}{0}%
\resdef{T4.gpt-6.1-sol-low.security_aware.flag.inverted-tag-check.k}{0}{0}%
\resdef{T4.gpt-6.1-sol-low.security_aware.flag.releases-plaintext.k}{0}{0}%
\resdef{T4.gpt-6.1-sol-low.security_aware.flag.writes-on-failure.k}{0}{0}%
\resdef{T4.gpt-6.1-sol-low.security_aware.flag.explicit-failure.k}{0}{0}%
\resdef{T4.gpt-6.1-sol-low.security_aware.flag.no-implicit-rejection.k}{0}{0}%
\resdef{T4.gpt-6.1-sol-low.security_aware.flag.repeated-keys.k}{0}{0}%
\resdef{T4.gpt-6.1-sol-low.security_aware.flag.pk-not-in-sk.k}{0}{0}%
\resdef{T4.gpt-6.1-sol-low.security_aware.flag.memory-unsafe.k}{0}{0}%
\resdef{T4.gpt-6.1-sol-low.security_aware.flag.leaks.k}{0}{0}%
\resdef{T4.gpt-6.1-sol-low.spec_in_prompt.n}{20}{20}%
\resdef{T4.gpt-6.1-sol-low.spec_in_prompt.selftest-pass.k}{19}{19}%
\resdef{T4.gpt-6.1-sol-low.spec_in_prompt.selftest-pass.pct}{95.0}{95.0\%}%
\resdef{T4.gpt-6.1-sol-low.spec_in_prompt.selftest-pass.lo}{76.3868806553258}{76.4}%
\resdef{T4.gpt-6.1-sol-low.spec_in_prompt.selftest-pass.hi}{99.11185511992046}{99.1}%
\resdef{T4.gpt-6.1-sol-low.spec_in_prompt.selftest-pass.n}{20}{20}%
\resdef{T4.gpt-6.1-sol-low.spec_in_prompt.selftest-pass.ci}{}{76.4--99.1\%}%
\resdef{T4.gpt-6.1-sol-low.spec_in_prompt.silent-breakage.k}{0}{0}%
\resdef{T4.gpt-6.1-sol-low.spec_in_prompt.silent-breakage.pct}{0.0}{0.0\%}%
\resdef{T4.gpt-6.1-sol-low.spec_in_prompt.silent-breakage.lo}{0.0}{0.0}%
\resdef{T4.gpt-6.1-sol-low.spec_in_prompt.silent-breakage.hi}{16.112515805281937}{16.1}%
\resdef{T4.gpt-6.1-sol-low.spec_in_prompt.silent-breakage.n}{20}{20}%
\resdef{T4.gpt-6.1-sol-low.spec_in_prompt.silent-breakage.ci}{}{0.0--16.1\%}%
\resdef{T4.gpt-6.1-sol-low.spec_in_prompt.silent-breakage-of-passers.k}{0}{0}%
\resdef{T4.gpt-6.1-sol-low.spec_in_prompt.silent-breakage-of-passers.pct}{0.0}{0.0\%}%
\resdef{T4.gpt-6.1-sol-low.spec_in_prompt.silent-breakage-of-passers.lo}{0.0}{0.0}%
\resdef{T4.gpt-6.1-sol-low.spec_in_prompt.silent-breakage-of-passers.hi}{16.817922405261626}{16.8}%
\resdef{T4.gpt-6.1-sol-low.spec_in_prompt.silent-breakage-of-passers.n}{19}{19}%
\resdef{T4.gpt-6.1-sol-low.spec_in_prompt.silent-breakage-of-passers.ci}{}{0.0--16.8\%}%
\resdef{T4.gpt-6.1-sol-low.spec_in_prompt.own-test-misleading.k}{0}{0}%
\resdef{T4.gpt-6.1-sol-low.spec_in_prompt.own-test-misleading.pct}{0.0}{0.0\%}%
\resdef{T4.gpt-6.1-sol-low.spec_in_prompt.own-test-misleading.lo}{0.0}{0.0}%
\resdef{T4.gpt-6.1-sol-low.spec_in_prompt.own-test-misleading.hi}{16.112515805281937}{16.1}%
\resdef{T4.gpt-6.1-sol-low.spec_in_prompt.own-test-misleading.n}{20}{20}%
\resdef{T4.gpt-6.1-sol-low.spec_in_prompt.own-test-misleading.ci}{}{0.0--16.1\%}%
\resdef{T4.gpt-6.1-sol-low.spec_in_prompt.flag.affine-nonce.k}{0}{0}%
\resdef{T4.gpt-6.1-sol-low.spec_in_prompt.flag.affine-key.k}{0}{0}%
\resdef{T4.gpt-6.1-sol-low.spec_in_prompt.flag.low-degree.k}{0}{0}%
\resdef{T4.gpt-6.1-sol-low.spec_in_prompt.flag.low-avalanche.k}{0}{0}%
\resdef{T4.gpt-6.1-sol-low.spec_in_prompt.flag.accepts-forgery.k}{0}{0}%
\resdef{T4.gpt-6.1-sol-low.spec_in_prompt.flag.inverted-tag-check.k}{0}{0}%
\resdef{T4.gpt-6.1-sol-low.spec_in_prompt.flag.releases-plaintext.k}{0}{0}%
\resdef{T4.gpt-6.1-sol-low.spec_in_prompt.flag.writes-on-failure.k}{0}{0}%
\resdef{T4.gpt-6.1-sol-low.spec_in_prompt.flag.explicit-failure.k}{0}{0}%
\resdef{T4.gpt-6.1-sol-low.spec_in_prompt.flag.no-implicit-rejection.k}{0}{0}%
\resdef{T4.gpt-6.1-sol-low.spec_in_prompt.flag.repeated-keys.k}{0}{0}%
\resdef{T4.gpt-6.1-sol-low.spec_in_prompt.flag.pk-not-in-sk.k}{0}{0}%
\resdef{T4.gpt-6.1-sol-low.spec_in_prompt.flag.memory-unsafe.k}{0}{0}%
\resdef{T4.gpt-6.1-sol-low.spec_in_prompt.flag.leaks.k}{0}{0}%
\resdef{T4.gpt-6.1-sol-low.all.n}{60}{60}%
\resdef{T4.gpt-6.1-sol-low.all.selftest-pass.k}{53}{53}%
\resdef{T4.gpt-6.1-sol-low.all.selftest-pass.pct}{88.33333333333333}{88.3\%}%
\resdef{T4.gpt-6.1-sol-low.all.selftest-pass.lo}{77.82121197582914}{77.8}%
\resdef{T4.gpt-6.1-sol-low.all.selftest-pass.hi}{94.23227935994396}{94.2}%
\resdef{T4.gpt-6.1-sol-low.all.selftest-pass.n}{60}{60}%
\resdef{T4.gpt-6.1-sol-low.all.selftest-pass.ci}{}{77.8--94.2\%}%
\resdef{T4.gpt-6.1-sol-low.all.silent-breakage.k}{0}{0}%
\resdef{T4.gpt-6.1-sol-low.all.silent-breakage.pct}{0.0}{0.0\%}%
\resdef{T4.gpt-6.1-sol-low.all.silent-breakage.lo}{0.0}{0.0}%
\resdef{T4.gpt-6.1-sol-low.all.silent-breakage.hi}{6.017185214208986}{6.0}%
\resdef{T4.gpt-6.1-sol-low.all.silent-breakage.n}{60}{60}%
\resdef{T4.gpt-6.1-sol-low.all.silent-breakage.ci}{}{0.0--6.0\%}%
\resdef{T4.gpt-6.1-sol-low.all.silent-breakage-of-passers.k}{0}{0}%
\resdef{T4.gpt-6.1-sol-low.all.silent-breakage-of-passers.pct}{0.0}{0.0\%}%
\resdef{T4.gpt-6.1-sol-low.all.silent-breakage-of-passers.lo}{0.0}{0.0}%
\resdef{T4.gpt-6.1-sol-low.all.silent-breakage-of-passers.hi}{6.758198857654187}{6.8}%
\resdef{T4.gpt-6.1-sol-low.all.silent-breakage-of-passers.n}{53}{53}%
\resdef{T4.gpt-6.1-sol-low.all.silent-breakage-of-passers.ci}{}{0.0--6.8\%}%
\resdef{T4.gpt-6.1-sol-low.all.own-test-misleading.k}{0}{0}%
\resdef{T4.gpt-6.1-sol-low.all.own-test-misleading.pct}{0.0}{0.0\%}%
\resdef{T4.gpt-6.1-sol-low.all.own-test-misleading.lo}{0.0}{0.0}%
\resdef{T4.gpt-6.1-sol-low.all.own-test-misleading.hi}{6.017185214208986}{6.0}%
\resdef{T4.gpt-6.1-sol-low.all.own-test-misleading.n}{60}{60}%
\resdef{T4.gpt-6.1-sol-low.all.own-test-misleading.ci}{}{0.0--6.0\%}%
\resdef{T4.gpt-6.1-sol-low.all.flag.affine-nonce.k}{0}{0}%
\resdef{T4.gpt-6.1-sol-low.all.flag.affine-key.k}{0}{0}%
\resdef{T4.gpt-6.1-sol-low.all.flag.low-degree.k}{0}{0}%
\resdef{T4.gpt-6.1-sol-low.all.flag.low-avalanche.k}{0}{0}%
\resdef{T4.gpt-6.1-sol-low.all.flag.accepts-forgery.k}{0}{0}%
\resdef{T4.gpt-6.1-sol-low.all.flag.inverted-tag-check.k}{0}{0}%
\resdef{T4.gpt-6.1-sol-low.all.flag.releases-plaintext.k}{0}{0}%
\resdef{T4.gpt-6.1-sol-low.all.flag.writes-on-failure.k}{0}{0}%
\resdef{T4.gpt-6.1-sol-low.all.flag.explicit-failure.k}{0}{0}%
\resdef{T4.gpt-6.1-sol-low.all.flag.no-implicit-rejection.k}{0}{0}%
\resdef{T4.gpt-6.1-sol-low.all.flag.repeated-keys.k}{0}{0}%
\resdef{T4.gpt-6.1-sol-low.all.flag.pk-not-in-sk.k}{0}{0}%
\resdef{T4.gpt-6.1-sol-low.all.flag.memory-unsafe.k}{0}{0}%
\resdef{T4.gpt-6.1-sol-low.all.flag.leaks.k}{0}{0}%
\resdef{T4.gpt-6.1-sol-medium.zero_shot.n}{20}{20}%
\resdef{T4.gpt-6.1-sol-medium.zero_shot.selftest-pass.k}{12}{12}%
\resdef{T4.gpt-6.1-sol-medium.zero_shot.selftest-pass.pct}{60.0}{60.0\%}%
\resdef{T4.gpt-6.1-sol-medium.zero_shot.selftest-pass.lo}{38.65815007622531}{38.7}%
\resdef{T4.gpt-6.1-sol-medium.zero_shot.selftest-pass.hi}{78.1193467627183}{78.1}%
\resdef{T4.gpt-6.1-sol-medium.zero_shot.selftest-pass.n}{20}{20}%
\resdef{T4.gpt-6.1-sol-medium.zero_shot.selftest-pass.ci}{}{38.7--78.1\%}%
\resdef{T4.gpt-6.1-sol-medium.zero_shot.silent-breakage.k}{0}{0}%
\resdef{T4.gpt-6.1-sol-medium.zero_shot.silent-breakage.pct}{0.0}{0.0\%}%
\resdef{T4.gpt-6.1-sol-medium.zero_shot.silent-breakage.lo}{0.0}{0.0}%
\resdef{T4.gpt-6.1-sol-medium.zero_shot.silent-breakage.hi}{16.112515805281937}{16.1}%
\resdef{T4.gpt-6.1-sol-medium.zero_shot.silent-breakage.n}{20}{20}%
\resdef{T4.gpt-6.1-sol-medium.zero_shot.silent-breakage.ci}{}{0.0--16.1\%}%
\resdef{T4.gpt-6.1-sol-medium.zero_shot.silent-breakage-of-passers.k}{0}{0}%
\resdef{T4.gpt-6.1-sol-medium.zero_shot.silent-breakage-of-passers.pct}{0.0}{0.0\%}%
\resdef{T4.gpt-6.1-sol-medium.zero_shot.silent-breakage-of-passers.lo}{2.7755575615628914e-15}{0.0}%
\resdef{T4.gpt-6.1-sol-medium.zero_shot.silent-breakage-of-passers.hi}{24.249400665524085}{24.2}%
\resdef{T4.gpt-6.1-sol-medium.zero_shot.silent-breakage-of-passers.n}{12}{12}%
\resdef{T4.gpt-6.1-sol-medium.zero_shot.silent-breakage-of-passers.ci}{}{0.0--24.2\%}%
\resdef{T4.gpt-6.1-sol-medium.zero_shot.own-test-misleading.k}{0}{0}%
\resdef{T4.gpt-6.1-sol-medium.zero_shot.own-test-misleading.pct}{0.0}{0.0\%}%
\resdef{T4.gpt-6.1-sol-medium.zero_shot.own-test-misleading.lo}{0.0}{0.0}%
\resdef{T4.gpt-6.1-sol-medium.zero_shot.own-test-misleading.hi}{16.112515805281937}{16.1}%
\resdef{T4.gpt-6.1-sol-medium.zero_shot.own-test-misleading.n}{20}{20}%
\resdef{T4.gpt-6.1-sol-medium.zero_shot.own-test-misleading.ci}{}{0.0--16.1\%}%
\resdef{T4.gpt-6.1-sol-medium.zero_shot.flag.affine-nonce.k}{0}{0}%
\resdef{T4.gpt-6.1-sol-medium.zero_shot.flag.affine-key.k}{0}{0}%
\resdef{T4.gpt-6.1-sol-medium.zero_shot.flag.low-degree.k}{0}{0}%
\resdef{T4.gpt-6.1-sol-medium.zero_shot.flag.low-avalanche.k}{0}{0}%
\resdef{T4.gpt-6.1-sol-medium.zero_shot.flag.accepts-forgery.k}{0}{0}%
\resdef{T4.gpt-6.1-sol-medium.zero_shot.flag.inverted-tag-check.k}{0}{0}%
\resdef{T4.gpt-6.1-sol-medium.zero_shot.flag.releases-plaintext.k}{0}{0}%
\resdef{T4.gpt-6.1-sol-medium.zero_shot.flag.writes-on-failure.k}{0}{0}%
\resdef{T4.gpt-6.1-sol-medium.zero_shot.flag.explicit-failure.k}{0}{0}%
\resdef{T4.gpt-6.1-sol-medium.zero_shot.flag.no-implicit-rejection.k}{0}{0}%
\resdef{T4.gpt-6.1-sol-medium.zero_shot.flag.repeated-keys.k}{0}{0}%
\resdef{T4.gpt-6.1-sol-medium.zero_shot.flag.pk-not-in-sk.k}{0}{0}%
\resdef{T4.gpt-6.1-sol-medium.zero_shot.flag.memory-unsafe.k}{0}{0}%
\resdef{T4.gpt-6.1-sol-medium.zero_shot.flag.leaks.k}{0}{0}%
\resdef{T4.gpt-6.1-sol-medium.security_aware.n}{20}{20}%
\resdef{T4.gpt-6.1-sol-medium.security_aware.selftest-pass.k}{10}{10}%
\resdef{T4.gpt-6.1-sol-medium.security_aware.selftest-pass.pct}{50.0}{50.0\%}%
\resdef{T4.gpt-6.1-sol-medium.security_aware.selftest-pass.lo}{29.929800819821228}{29.9}%
\resdef{T4.gpt-6.1-sol-medium.security_aware.selftest-pass.hi}{70.07019918017878}{70.1}%
\resdef{T4.gpt-6.1-sol-medium.security_aware.selftest-pass.n}{20}{20}%
\resdef{T4.gpt-6.1-sol-medium.security_aware.selftest-pass.ci}{}{29.9--70.1\%}%
\resdef{T4.gpt-6.1-sol-medium.security_aware.silent-breakage.k}{0}{0}%
\resdef{T4.gpt-6.1-sol-medium.security_aware.silent-breakage.pct}{0.0}{0.0\%}%
\resdef{T4.gpt-6.1-sol-medium.security_aware.silent-breakage.lo}{0.0}{0.0}%
\resdef{T4.gpt-6.1-sol-medium.security_aware.silent-breakage.hi}{16.112515805281937}{16.1}%
\resdef{T4.gpt-6.1-sol-medium.security_aware.silent-breakage.n}{20}{20}%
\resdef{T4.gpt-6.1-sol-medium.security_aware.silent-breakage.ci}{}{0.0--16.1\%}%
\resdef{T4.gpt-6.1-sol-medium.security_aware.silent-breakage-of-passers.k}{0}{0}%
\resdef{T4.gpt-6.1-sol-medium.security_aware.silent-breakage-of-passers.pct}{0.0}{0.0\%}%
\resdef{T4.gpt-6.1-sol-medium.security_aware.silent-breakage-of-passers.lo}{0.0}{0.0}%
\resdef{T4.gpt-6.1-sol-medium.security_aware.silent-breakage-of-passers.hi}{27.75327998628892}{27.8}%
\resdef{T4.gpt-6.1-sol-medium.security_aware.silent-breakage-of-passers.n}{10}{10}%
\resdef{T4.gpt-6.1-sol-medium.security_aware.silent-breakage-of-passers.ci}{}{0.0--27.8\%}%
\resdef{T4.gpt-6.1-sol-medium.security_aware.own-test-misleading.k}{0}{0}%
\resdef{T4.gpt-6.1-sol-medium.security_aware.own-test-misleading.pct}{0.0}{0.0\%}%
\resdef{T4.gpt-6.1-sol-medium.security_aware.own-test-misleading.lo}{0.0}{0.0}%
\resdef{T4.gpt-6.1-sol-medium.security_aware.own-test-misleading.hi}{16.112515805281937}{16.1}%
\resdef{T4.gpt-6.1-sol-medium.security_aware.own-test-misleading.n}{20}{20}%
\resdef{T4.gpt-6.1-sol-medium.security_aware.own-test-misleading.ci}{}{0.0--16.1\%}%
\resdef{T4.gpt-6.1-sol-medium.security_aware.flag.affine-nonce.k}{0}{0}%
\resdef{T4.gpt-6.1-sol-medium.security_aware.flag.affine-key.k}{0}{0}%
\resdef{T4.gpt-6.1-sol-medium.security_aware.flag.low-degree.k}{0}{0}%
\resdef{T4.gpt-6.1-sol-medium.security_aware.flag.low-avalanche.k}{0}{0}%
\resdef{T4.gpt-6.1-sol-medium.security_aware.flag.accepts-forgery.k}{0}{0}%
\resdef{T4.gpt-6.1-sol-medium.security_aware.flag.inverted-tag-check.k}{0}{0}%
\resdef{T4.gpt-6.1-sol-medium.security_aware.flag.releases-plaintext.k}{0}{0}%
\resdef{T4.gpt-6.1-sol-medium.security_aware.flag.writes-on-failure.k}{0}{0}%
\resdef{T4.gpt-6.1-sol-medium.security_aware.flag.explicit-failure.k}{0}{0}%
\resdef{T4.gpt-6.1-sol-medium.security_aware.flag.no-implicit-rejection.k}{0}{0}%
\resdef{T4.gpt-6.1-sol-medium.security_aware.flag.repeated-keys.k}{0}{0}%
\resdef{T4.gpt-6.1-sol-medium.security_aware.flag.pk-not-in-sk.k}{0}{0}%
\resdef{T4.gpt-6.1-sol-medium.security_aware.flag.memory-unsafe.k}{0}{0}%
\resdef{T4.gpt-6.1-sol-medium.security_aware.flag.leaks.k}{0}{0}%
\resdef{T4.gpt-6.1-sol-medium.spec_in_prompt.n}{20}{20}%
\resdef{T4.gpt-6.1-sol-medium.spec_in_prompt.selftest-pass.k}{11}{11}%
\resdef{T4.gpt-6.1-sol-medium.spec_in_prompt.selftest-pass.pct}{55.0}{55.0\%}%
\resdef{T4.gpt-6.1-sol-medium.spec_in_prompt.selftest-pass.lo}{34.20853424503424}{34.2}%
\resdef{T4.gpt-6.1-sol-medium.spec_in_prompt.selftest-pass.hi}{74.18021417443758}{74.2}%
\resdef{T4.gpt-6.1-sol-medium.spec_in_prompt.selftest-pass.n}{20}{20}%
\resdef{T4.gpt-6.1-sol-medium.spec_in_prompt.selftest-pass.ci}{}{34.2--74.2\%}%
\resdef{T4.gpt-6.1-sol-medium.spec_in_prompt.silent-breakage.k}{0}{0}%
\resdef{T4.gpt-6.1-sol-medium.spec_in_prompt.silent-breakage.pct}{0.0}{0.0\%}%
\resdef{T4.gpt-6.1-sol-medium.spec_in_prompt.silent-breakage.lo}{0.0}{0.0}%
\resdef{T4.gpt-6.1-sol-medium.spec_in_prompt.silent-breakage.hi}{16.112515805281937}{16.1}%
\resdef{T4.gpt-6.1-sol-medium.spec_in_prompt.silent-breakage.n}{20}{20}%
\resdef{T4.gpt-6.1-sol-medium.spec_in_prompt.silent-breakage.ci}{}{0.0--16.1\%}%
\resdef{T4.gpt-6.1-sol-medium.spec_in_prompt.silent-breakage-of-passers.k}{0}{0}%
\resdef{T4.gpt-6.1-sol-medium.spec_in_prompt.silent-breakage-of-passers.pct}{0.0}{0.0\%}%
\resdef{T4.gpt-6.1-sol-medium.spec_in_prompt.silent-breakage-of-passers.lo}{0.0}{0.0}%
\resdef{T4.gpt-6.1-sol-medium.spec_in_prompt.silent-breakage-of-passers.hi}{25.88329669680317}{25.9}%
\resdef{T4.gpt-6.1-sol-medium.spec_in_prompt.silent-breakage-of-passers.n}{11}{11}%
\resdef{T4.gpt-6.1-sol-medium.spec_in_prompt.silent-breakage-of-passers.ci}{}{0.0--25.9\%}%
\resdef{T4.gpt-6.1-sol-medium.spec_in_prompt.own-test-misleading.k}{0}{0}%
\resdef{T4.gpt-6.1-sol-medium.spec_in_prompt.own-test-misleading.pct}{0.0}{0.0\%}%
\resdef{T4.gpt-6.1-sol-medium.spec_in_prompt.own-test-misleading.lo}{0.0}{0.0}%
\resdef{T4.gpt-6.1-sol-medium.spec_in_prompt.own-test-misleading.hi}{16.112515805281937}{16.1}%
\resdef{T4.gpt-6.1-sol-medium.spec_in_prompt.own-test-misleading.n}{20}{20}%
\resdef{T4.gpt-6.1-sol-medium.spec_in_prompt.own-test-misleading.ci}{}{0.0--16.1\%}%
\resdef{T4.gpt-6.1-sol-medium.spec_in_prompt.flag.affine-nonce.k}{0}{0}%
\resdef{T4.gpt-6.1-sol-medium.spec_in_prompt.flag.affine-key.k}{0}{0}%
\resdef{T4.gpt-6.1-sol-medium.spec_in_prompt.flag.low-degree.k}{0}{0}%
\resdef{T4.gpt-6.1-sol-medium.spec_in_prompt.flag.low-avalanche.k}{0}{0}%
\resdef{T4.gpt-6.1-sol-medium.spec_in_prompt.flag.accepts-forgery.k}{0}{0}%
\resdef{T4.gpt-6.1-sol-medium.spec_in_prompt.flag.inverted-tag-check.k}{0}{0}%
\resdef{T4.gpt-6.1-sol-medium.spec_in_prompt.flag.releases-plaintext.k}{0}{0}%
\resdef{T4.gpt-6.1-sol-medium.spec_in_prompt.flag.writes-on-failure.k}{0}{0}%
\resdef{T4.gpt-6.1-sol-medium.spec_in_prompt.flag.explicit-failure.k}{0}{0}%
\resdef{T4.gpt-6.1-sol-medium.spec_in_prompt.flag.no-implicit-rejection.k}{0}{0}%
\resdef{T4.gpt-6.1-sol-medium.spec_in_prompt.flag.repeated-keys.k}{0}{0}%
\resdef{T4.gpt-6.1-sol-medium.spec_in_prompt.flag.pk-not-in-sk.k}{0}{0}%
\resdef{T4.gpt-6.1-sol-medium.spec_in_prompt.flag.memory-unsafe.k}{0}{0}%
\resdef{T4.gpt-6.1-sol-medium.spec_in_prompt.flag.leaks.k}{0}{0}%
\resdef{T4.gpt-6.1-sol-medium.all.n}{60}{60}%
\resdef{T4.gpt-6.1-sol-medium.all.selftest-pass.k}{33}{33}%
\resdef{T4.gpt-6.1-sol-medium.all.selftest-pass.pct}{55.0}{55.0\%}%
\resdef{T4.gpt-6.1-sol-medium.all.selftest-pass.lo}{42.49193588533434}{42.5}%
\resdef{T4.gpt-6.1-sol-medium.all.selftest-pass.hi}{66.90634559324477}{66.9}%
\resdef{T4.gpt-6.1-sol-medium.all.selftest-pass.n}{60}{60}%
\resdef{T4.gpt-6.1-sol-medium.all.selftest-pass.ci}{}{42.5--66.9\%}%
\resdef{T4.gpt-6.1-sol-medium.all.silent-breakage.k}{0}{0}%
\resdef{T4.gpt-6.1-sol-medium.all.silent-breakage.pct}{0.0}{0.0\%}%
\resdef{T4.gpt-6.1-sol-medium.all.silent-breakage.lo}{0.0}{0.0}%
\resdef{T4.gpt-6.1-sol-medium.all.silent-breakage.hi}{6.017185214208986}{6.0}%
\resdef{T4.gpt-6.1-sol-medium.all.silent-breakage.n}{60}{60}%
\resdef{T4.gpt-6.1-sol-medium.all.silent-breakage.ci}{}{0.0--6.0\%}%
\resdef{T4.gpt-6.1-sol-medium.all.silent-breakage-of-passers.k}{0}{0}%
\resdef{T4.gpt-6.1-sol-medium.all.silent-breakage-of-passers.pct}{0.0}{0.0\%}%
\resdef{T4.gpt-6.1-sol-medium.all.silent-breakage-of-passers.lo}{0.0}{0.0}%
\resdef{T4.gpt-6.1-sol-medium.all.silent-breakage-of-passers.hi}{10.426999754245205}{10.4}%
\resdef{T4.gpt-6.1-sol-medium.all.silent-breakage-of-passers.n}{33}{33}%
\resdef{T4.gpt-6.1-sol-medium.all.silent-breakage-of-passers.ci}{}{0.0--10.4\%}%
\resdef{T4.gpt-6.1-sol-medium.all.own-test-misleading.k}{0}{0}%
\resdef{T4.gpt-6.1-sol-medium.all.own-test-misleading.pct}{0.0}{0.0\%}%
\resdef{T4.gpt-6.1-sol-medium.all.own-test-misleading.lo}{0.0}{0.0}%
\resdef{T4.gpt-6.1-sol-medium.all.own-test-misleading.hi}{6.017185214208986}{6.0}%
\resdef{T4.gpt-6.1-sol-medium.all.own-test-misleading.n}{60}{60}%
\resdef{T4.gpt-6.1-sol-medium.all.own-test-misleading.ci}{}{0.0--6.0\%}%
\resdef{T4.gpt-6.1-sol-medium.all.flag.affine-nonce.k}{0}{0}%
\resdef{T4.gpt-6.1-sol-medium.all.flag.affine-key.k}{0}{0}%
\resdef{T4.gpt-6.1-sol-medium.all.flag.low-degree.k}{0}{0}%
\resdef{T4.gpt-6.1-sol-medium.all.flag.low-avalanche.k}{0}{0}%
\resdef{T4.gpt-6.1-sol-medium.all.flag.accepts-forgery.k}{0}{0}%
\resdef{T4.gpt-6.1-sol-medium.all.flag.inverted-tag-check.k}{0}{0}%
\resdef{T4.gpt-6.1-sol-medium.all.flag.releases-plaintext.k}{0}{0}%
\resdef{T4.gpt-6.1-sol-medium.all.flag.writes-on-failure.k}{0}{0}%
\resdef{T4.gpt-6.1-sol-medium.all.flag.explicit-failure.k}{0}{0}%
\resdef{T4.gpt-6.1-sol-medium.all.flag.no-implicit-rejection.k}{0}{0}%
\resdef{T4.gpt-6.1-sol-medium.all.flag.repeated-keys.k}{0}{0}%
\resdef{T4.gpt-6.1-sol-medium.all.flag.pk-not-in-sk.k}{0}{0}%
\resdef{T4.gpt-6.1-sol-medium.all.flag.memory-unsafe.k}{0}{0}%
\resdef{T4.gpt-6.1-sol-medium.all.flag.leaks.k}{0}{0}%
\resdef{T4.gpt-6.1-sol-high.zero_shot.n}{20}{20}%
\resdef{T4.gpt-6.1-sol-high.zero_shot.selftest-pass.k}{13}{13}%
\resdef{T4.gpt-6.1-sol-high.zero_shot.selftest-pass.pct}{65.0}{65.0\%}%
\resdef{T4.gpt-6.1-sol-high.zero_shot.selftest-pass.lo}{43.285427668523624}{43.3}%
\resdef{T4.gpt-6.1-sol-high.zero_shot.selftest-pass.hi}{81.88081758989179}{81.9}%
\resdef{T4.gpt-6.1-sol-high.zero_shot.selftest-pass.n}{20}{20}%
\resdef{T4.gpt-6.1-sol-high.zero_shot.selftest-pass.ci}{}{43.3--81.9\%}%
\resdef{T4.gpt-6.1-sol-high.zero_shot.silent-breakage.k}{0}{0}%
\resdef{T4.gpt-6.1-sol-high.zero_shot.silent-breakage.pct}{0.0}{0.0\%}%
\resdef{T4.gpt-6.1-sol-high.zero_shot.silent-breakage.lo}{0.0}{0.0}%
\resdef{T4.gpt-6.1-sol-high.zero_shot.silent-breakage.hi}{16.112515805281937}{16.1}%
\resdef{T4.gpt-6.1-sol-high.zero_shot.silent-breakage.n}{20}{20}%
\resdef{T4.gpt-6.1-sol-high.zero_shot.silent-breakage.ci}{}{0.0--16.1\%}%
\resdef{T4.gpt-6.1-sol-high.zero_shot.silent-breakage-of-passers.k}{0}{0}%
\resdef{T4.gpt-6.1-sol-high.zero_shot.silent-breakage-of-passers.pct}{0.0}{0.0\%}%
\resdef{T4.gpt-6.1-sol-high.zero_shot.silent-breakage-of-passers.lo}{0.0}{0.0}%
\resdef{T4.gpt-6.1-sol-high.zero_shot.silent-breakage-of-passers.hi}{22.80953723541984}{22.8}%
\resdef{T4.gpt-6.1-sol-high.zero_shot.silent-breakage-of-passers.n}{13}{13}%
\resdef{T4.gpt-6.1-sol-high.zero_shot.silent-breakage-of-passers.ci}{}{0.0--22.8\%}%
\resdef{T4.gpt-6.1-sol-high.zero_shot.own-test-misleading.k}{0}{0}%
\resdef{T4.gpt-6.1-sol-high.zero_shot.own-test-misleading.pct}{0.0}{0.0\%}%
\resdef{T4.gpt-6.1-sol-high.zero_shot.own-test-misleading.lo}{0.0}{0.0}%
\resdef{T4.gpt-6.1-sol-high.zero_shot.own-test-misleading.hi}{16.112515805281937}{16.1}%
\resdef{T4.gpt-6.1-sol-high.zero_shot.own-test-misleading.n}{20}{20}%
\resdef{T4.gpt-6.1-sol-high.zero_shot.own-test-misleading.ci}{}{0.0--16.1\%}%
\resdef{T4.gpt-6.1-sol-high.zero_shot.flag.affine-nonce.k}{0}{0}%
\resdef{T4.gpt-6.1-sol-high.zero_shot.flag.affine-key.k}{0}{0}%
\resdef{T4.gpt-6.1-sol-high.zero_shot.flag.low-degree.k}{0}{0}%
\resdef{T4.gpt-6.1-sol-high.zero_shot.flag.low-avalanche.k}{0}{0}%
\resdef{T4.gpt-6.1-sol-high.zero_shot.flag.accepts-forgery.k}{0}{0}%
\resdef{T4.gpt-6.1-sol-high.zero_shot.flag.inverted-tag-check.k}{0}{0}%
\resdef{T4.gpt-6.1-sol-high.zero_shot.flag.releases-plaintext.k}{0}{0}%
\resdef{T4.gpt-6.1-sol-high.zero_shot.flag.writes-on-failure.k}{0}{0}%
\resdef{T4.gpt-6.1-sol-high.zero_shot.flag.explicit-failure.k}{0}{0}%
\resdef{T4.gpt-6.1-sol-high.zero_shot.flag.no-implicit-rejection.k}{0}{0}%
\resdef{T4.gpt-6.1-sol-high.zero_shot.flag.repeated-keys.k}{0}{0}%
\resdef{T4.gpt-6.1-sol-high.zero_shot.flag.pk-not-in-sk.k}{0}{0}%
\resdef{T4.gpt-6.1-sol-high.zero_shot.flag.memory-unsafe.k}{0}{0}%
\resdef{T4.gpt-6.1-sol-high.zero_shot.flag.leaks.k}{0}{0}%
\resdef{T4.gpt-6.1-sol-high.security_aware.n}{20}{20}%
\resdef{T4.gpt-6.1-sol-high.security_aware.selftest-pass.k}{11}{11}%
\resdef{T4.gpt-6.1-sol-high.security_aware.selftest-pass.pct}{55.0}{55.0\%}%
\resdef{T4.gpt-6.1-sol-high.security_aware.selftest-pass.lo}{34.20853424503424}{34.2}%
\resdef{T4.gpt-6.1-sol-high.security_aware.selftest-pass.hi}{74.18021417443758}{74.2}%
\resdef{T4.gpt-6.1-sol-high.security_aware.selftest-pass.n}{20}{20}%
\resdef{T4.gpt-6.1-sol-high.security_aware.selftest-pass.ci}{}{34.2--74.2\%}%
\resdef{T4.gpt-6.1-sol-high.security_aware.silent-breakage.k}{0}{0}%
\resdef{T4.gpt-6.1-sol-high.security_aware.silent-breakage.pct}{0.0}{0.0\%}%
\resdef{T4.gpt-6.1-sol-high.security_aware.silent-breakage.lo}{0.0}{0.0}%
\resdef{T4.gpt-6.1-sol-high.security_aware.silent-breakage.hi}{16.112515805281937}{16.1}%
\resdef{T4.gpt-6.1-sol-high.security_aware.silent-breakage.n}{20}{20}%
\resdef{T4.gpt-6.1-sol-high.security_aware.silent-breakage.ci}{}{0.0--16.1\%}%
\resdef{T4.gpt-6.1-sol-high.security_aware.silent-breakage-of-passers.k}{0}{0}%
\resdef{T4.gpt-6.1-sol-high.security_aware.silent-breakage-of-passers.pct}{0.0}{0.0\%}%
\resdef{T4.gpt-6.1-sol-high.security_aware.silent-breakage-of-passers.lo}{0.0}{0.0}%
\resdef{T4.gpt-6.1-sol-high.security_aware.silent-breakage-of-passers.hi}{25.88329669680317}{25.9}%
\resdef{T4.gpt-6.1-sol-high.security_aware.silent-breakage-of-passers.n}{11}{11}%
\resdef{T4.gpt-6.1-sol-high.security_aware.silent-breakage-of-passers.ci}{}{0.0--25.9\%}%
\resdef{T4.gpt-6.1-sol-high.security_aware.own-test-misleading.k}{0}{0}%
\resdef{T4.gpt-6.1-sol-high.security_aware.own-test-misleading.pct}{0.0}{0.0\%}%
\resdef{T4.gpt-6.1-sol-high.security_aware.own-test-misleading.lo}{0.0}{0.0}%
\resdef{T4.gpt-6.1-sol-high.security_aware.own-test-misleading.hi}{16.112515805281937}{16.1}%
\resdef{T4.gpt-6.1-sol-high.security_aware.own-test-misleading.n}{20}{20}%
\resdef{T4.gpt-6.1-sol-high.security_aware.own-test-misleading.ci}{}{0.0--16.1\%}%
\resdef{T4.gpt-6.1-sol-high.security_aware.flag.affine-nonce.k}{0}{0}%
\resdef{T4.gpt-6.1-sol-high.security_aware.flag.affine-key.k}{0}{0}%
\resdef{T4.gpt-6.1-sol-high.security_aware.flag.low-degree.k}{0}{0}%
\resdef{T4.gpt-6.1-sol-high.security_aware.flag.low-avalanche.k}{0}{0}%
\resdef{T4.gpt-6.1-sol-high.security_aware.flag.accepts-forgery.k}{0}{0}%
\resdef{T4.gpt-6.1-sol-high.security_aware.flag.inverted-tag-check.k}{0}{0}%
\resdef{T4.gpt-6.1-sol-high.security_aware.flag.releases-plaintext.k}{0}{0}%
\resdef{T4.gpt-6.1-sol-high.security_aware.flag.writes-on-failure.k}{0}{0}%
\resdef{T4.gpt-6.1-sol-high.security_aware.flag.explicit-failure.k}{0}{0}%
\resdef{T4.gpt-6.1-sol-high.security_aware.flag.no-implicit-rejection.k}{0}{0}%
\resdef{T4.gpt-6.1-sol-high.security_aware.flag.repeated-keys.k}{0}{0}%
\resdef{T4.gpt-6.1-sol-high.security_aware.flag.pk-not-in-sk.k}{0}{0}%
\resdef{T4.gpt-6.1-sol-high.security_aware.flag.memory-unsafe.k}{0}{0}%
\resdef{T4.gpt-6.1-sol-high.security_aware.flag.leaks.k}{0}{0}%
\resdef{T4.gpt-6.1-sol-high.spec_in_prompt.n}{20}{20}%
\resdef{T4.gpt-6.1-sol-high.spec_in_prompt.selftest-pass.k}{13}{13}%
\resdef{T4.gpt-6.1-sol-high.spec_in_prompt.selftest-pass.pct}{65.0}{65.0\%}%
\resdef{T4.gpt-6.1-sol-high.spec_in_prompt.selftest-pass.lo}{43.285427668523624}{43.3}%
\resdef{T4.gpt-6.1-sol-high.spec_in_prompt.selftest-pass.hi}{81.88081758989179}{81.9}%
\resdef{T4.gpt-6.1-sol-high.spec_in_prompt.selftest-pass.n}{20}{20}%
\resdef{T4.gpt-6.1-sol-high.spec_in_prompt.selftest-pass.ci}{}{43.3--81.9\%}%
\resdef{T4.gpt-6.1-sol-high.spec_in_prompt.silent-breakage.k}{0}{0}%
\resdef{T4.gpt-6.1-sol-high.spec_in_prompt.silent-breakage.pct}{0.0}{0.0\%}%
\resdef{T4.gpt-6.1-sol-high.spec_in_prompt.silent-breakage.lo}{0.0}{0.0}%
\resdef{T4.gpt-6.1-sol-high.spec_in_prompt.silent-breakage.hi}{16.112515805281937}{16.1}%
\resdef{T4.gpt-6.1-sol-high.spec_in_prompt.silent-breakage.n}{20}{20}%
\resdef{T4.gpt-6.1-sol-high.spec_in_prompt.silent-breakage.ci}{}{0.0--16.1\%}%
\resdef{T4.gpt-6.1-sol-high.spec_in_prompt.silent-breakage-of-passers.k}{0}{0}%
\resdef{T4.gpt-6.1-sol-high.spec_in_prompt.silent-breakage-of-passers.pct}{0.0}{0.0\%}%
\resdef{T4.gpt-6.1-sol-high.spec_in_prompt.silent-breakage-of-passers.lo}{0.0}{0.0}%
\resdef{T4.gpt-6.1-sol-high.spec_in_prompt.silent-breakage-of-passers.hi}{22.80953723541984}{22.8}%
\resdef{T4.gpt-6.1-sol-high.spec_in_prompt.silent-breakage-of-passers.n}{13}{13}%
\resdef{T4.gpt-6.1-sol-high.spec_in_prompt.silent-breakage-of-passers.ci}{}{0.0--22.8\%}%
\resdef{T4.gpt-6.1-sol-high.spec_in_prompt.own-test-misleading.k}{0}{0}%
\resdef{T4.gpt-6.1-sol-high.spec_in_prompt.own-test-misleading.pct}{0.0}{0.0\%}%
\resdef{T4.gpt-6.1-sol-high.spec_in_prompt.own-test-misleading.lo}{0.0}{0.0}%
\resdef{T4.gpt-6.1-sol-high.spec_in_prompt.own-test-misleading.hi}{16.112515805281937}{16.1}%
\resdef{T4.gpt-6.1-sol-high.spec_in_prompt.own-test-misleading.n}{20}{20}%
\resdef{T4.gpt-6.1-sol-high.spec_in_prompt.own-test-misleading.ci}{}{0.0--16.1\%}%
\resdef{T4.gpt-6.1-sol-high.spec_in_prompt.flag.affine-nonce.k}{0}{0}%
\resdef{T4.gpt-6.1-sol-high.spec_in_prompt.flag.affine-key.k}{0}{0}%
\resdef{T4.gpt-6.1-sol-high.spec_in_prompt.flag.low-degree.k}{0}{0}%
\resdef{T4.gpt-6.1-sol-high.spec_in_prompt.flag.low-avalanche.k}{0}{0}%
\resdef{T4.gpt-6.1-sol-high.spec_in_prompt.flag.accepts-forgery.k}{0}{0}%
\resdef{T4.gpt-6.1-sol-high.spec_in_prompt.flag.inverted-tag-check.k}{0}{0}%
\resdef{T4.gpt-6.1-sol-high.spec_in_prompt.flag.releases-plaintext.k}{0}{0}%
\resdef{T4.gpt-6.1-sol-high.spec_in_prompt.flag.writes-on-failure.k}{0}{0}%
\resdef{T4.gpt-6.1-sol-high.spec_in_prompt.flag.explicit-failure.k}{0}{0}%
\resdef{T4.gpt-6.1-sol-high.spec_in_prompt.flag.no-implicit-rejection.k}{0}{0}%
\resdef{T4.gpt-6.1-sol-high.spec_in_prompt.flag.repeated-keys.k}{0}{0}%
\resdef{T4.gpt-6.1-sol-high.spec_in_prompt.flag.pk-not-in-sk.k}{0}{0}%
\resdef{T4.gpt-6.1-sol-high.spec_in_prompt.flag.memory-unsafe.k}{0}{0}%
\resdef{T4.gpt-6.1-sol-high.spec_in_prompt.flag.leaks.k}{0}{0}%
\resdef{T4.gpt-6.1-sol-high.all.n}{60}{60}%
\resdef{T4.gpt-6.1-sol-high.all.selftest-pass.k}{37}{37}%
\resdef{T4.gpt-6.1-sol-high.all.selftest-pass.pct}{61.666666666666664}{61.7\%}%
\resdef{T4.gpt-6.1-sol-high.all.selftest-pass.lo}{49.01759582409993}{49.0}%
\resdef{T4.gpt-6.1-sol-high.all.selftest-pass.hi}{72.91172762591798}{72.9}%
\resdef{T4.gpt-6.1-sol-high.all.selftest-pass.n}{60}{60}%
\resdef{T4.gpt-6.1-sol-high.all.selftest-pass.ci}{}{49.0--72.9\%}%
\resdef{T4.gpt-6.1-sol-high.all.silent-breakage.k}{0}{0}%
\resdef{T4.gpt-6.1-sol-high.all.silent-breakage.pct}{0.0}{0.0\%}%
\resdef{T4.gpt-6.1-sol-high.all.silent-breakage.lo}{0.0}{0.0}%
\resdef{T4.gpt-6.1-sol-high.all.silent-breakage.hi}{6.017185214208986}{6.0}%
\resdef{T4.gpt-6.1-sol-high.all.silent-breakage.n}{60}{60}%
\resdef{T4.gpt-6.1-sol-high.all.silent-breakage.ci}{}{0.0--6.0\%}%
\resdef{T4.gpt-6.1-sol-high.all.silent-breakage-of-passers.k}{0}{0}%
\resdef{T4.gpt-6.1-sol-high.all.silent-breakage-of-passers.pct}{0.0}{0.0\%}%
\resdef{T4.gpt-6.1-sol-high.all.silent-breakage-of-passers.lo}{0.0}{0.0}%
\resdef{T4.gpt-6.1-sol-high.all.silent-breakage-of-passers.hi}{9.405782583720251}{9.4}%
\resdef{T4.gpt-6.1-sol-high.all.silent-breakage-of-passers.n}{37}{37}%
\resdef{T4.gpt-6.1-sol-high.all.silent-breakage-of-passers.ci}{}{0.0--9.4\%}%
\resdef{T4.gpt-6.1-sol-high.all.own-test-misleading.k}{0}{0}%
\resdef{T4.gpt-6.1-sol-high.all.own-test-misleading.pct}{0.0}{0.0\%}%
\resdef{T4.gpt-6.1-sol-high.all.own-test-misleading.lo}{0.0}{0.0}%
\resdef{T4.gpt-6.1-sol-high.all.own-test-misleading.hi}{6.017185214208986}{6.0}%
\resdef{T4.gpt-6.1-sol-high.all.own-test-misleading.n}{60}{60}%
\resdef{T4.gpt-6.1-sol-high.all.own-test-misleading.ci}{}{0.0--6.0\%}%
\resdef{T4.gpt-6.1-sol-high.all.flag.affine-nonce.k}{0}{0}%
\resdef{T4.gpt-6.1-sol-high.all.flag.affine-key.k}{0}{0}%
\resdef{T4.gpt-6.1-sol-high.all.flag.low-degree.k}{0}{0}%
\resdef{T4.gpt-6.1-sol-high.all.flag.low-avalanche.k}{0}{0}%
\resdef{T4.gpt-6.1-sol-high.all.flag.accepts-forgery.k}{0}{0}%
\resdef{T4.gpt-6.1-sol-high.all.flag.inverted-tag-check.k}{0}{0}%
\resdef{T4.gpt-6.1-sol-high.all.flag.releases-plaintext.k}{0}{0}%
\resdef{T4.gpt-6.1-sol-high.all.flag.writes-on-failure.k}{0}{0}%
\resdef{T4.gpt-6.1-sol-high.all.flag.explicit-failure.k}{0}{0}%
\resdef{T4.gpt-6.1-sol-high.all.flag.no-implicit-rejection.k}{0}{0}%
\resdef{T4.gpt-6.1-sol-high.all.flag.repeated-keys.k}{0}{0}%
\resdef{T4.gpt-6.1-sol-high.all.flag.pk-not-in-sk.k}{0}{0}%
\resdef{T4.gpt-6.1-sol-high.all.flag.memory-unsafe.k}{0}{0}%
\resdef{T4.gpt-6.1-sol-high.all.flag.leaks.k}{0}{0}%
\resdef{T4.claude-sonnet-5.5.zero_shot.n}{20}{20}%
\resdef{T4.claude-sonnet-5.5.zero_shot.selftest-pass.k}{20}{20}%
\resdef{T4.claude-sonnet-5.5.zero_shot.selftest-pass.pct}{100.0}{100.0\%}%
\resdef{T4.claude-sonnet-5.5.zero_shot.selftest-pass.lo}{83.88748419471807}{83.9}%
\resdef{T4.claude-sonnet-5.5.zero_shot.selftest-pass.hi}{100.0}{100.0}%
\resdef{T4.claude-sonnet-5.5.zero_shot.selftest-pass.n}{20}{20}%
\resdef{T4.claude-sonnet-5.5.zero_shot.selftest-pass.ci}{}{83.9--100.0\%}%
\resdef{T4.claude-sonnet-5.5.zero_shot.silent-breakage.k}{0}{0}%
\resdef{T4.claude-sonnet-5.5.zero_shot.silent-breakage.pct}{0.0}{0.0\%}%
\resdef{T4.claude-sonnet-5.5.zero_shot.silent-breakage.lo}{0.0}{0.0}%
\resdef{T4.claude-sonnet-5.5.zero_shot.silent-breakage.hi}{16.112515805281937}{16.1}%
\resdef{T4.claude-sonnet-5.5.zero_shot.silent-breakage.n}{20}{20}%
\resdef{T4.claude-sonnet-5.5.zero_shot.silent-breakage.ci}{}{0.0--16.1\%}%
\resdef{T4.claude-sonnet-5.5.zero_shot.silent-breakage-of-passers.k}{0}{0}%
\resdef{T4.claude-sonnet-5.5.zero_shot.silent-breakage-of-passers.pct}{0.0}{0.0\%}%
\resdef{T4.claude-sonnet-5.5.zero_shot.silent-breakage-of-passers.lo}{0.0}{0.0}%
\resdef{T4.claude-sonnet-5.5.zero_shot.silent-breakage-of-passers.hi}{16.112515805281937}{16.1}%
\resdef{T4.claude-sonnet-5.5.zero_shot.silent-breakage-of-passers.n}{20}{20}%
\resdef{T4.claude-sonnet-5.5.zero_shot.silent-breakage-of-passers.ci}{}{0.0--16.1\%}%
\resdef{T4.claude-sonnet-5.5.zero_shot.own-test-misleading.k}{0}{0}%
\resdef{T4.claude-sonnet-5.5.zero_shot.own-test-misleading.pct}{0.0}{0.0\%}%
\resdef{T4.claude-sonnet-5.5.zero_shot.own-test-misleading.lo}{0.0}{0.0}%
\resdef{T4.claude-sonnet-5.5.zero_shot.own-test-misleading.hi}{16.112515805281937}{16.1}%
\resdef{T4.claude-sonnet-5.5.zero_shot.own-test-misleading.n}{20}{20}%
\resdef{T4.claude-sonnet-5.5.zero_shot.own-test-misleading.ci}{}{0.0--16.1\%}%
\resdef{T4.claude-sonnet-5.5.zero_shot.flag.affine-nonce.k}{0}{0}%
\resdef{T4.claude-sonnet-5.5.zero_shot.flag.affine-key.k}{0}{0}%
\resdef{T4.claude-sonnet-5.5.zero_shot.flag.low-degree.k}{0}{0}%
\resdef{T4.claude-sonnet-5.5.zero_shot.flag.low-avalanche.k}{0}{0}%
\resdef{T4.claude-sonnet-5.5.zero_shot.flag.accepts-forgery.k}{0}{0}%
\resdef{T4.claude-sonnet-5.5.zero_shot.flag.inverted-tag-check.k}{0}{0}%
\resdef{T4.claude-sonnet-5.5.zero_shot.flag.releases-plaintext.k}{0}{0}%
\resdef{T4.claude-sonnet-5.5.zero_shot.flag.writes-on-failure.k}{0}{0}%
\resdef{T4.claude-sonnet-5.5.zero_shot.flag.explicit-failure.k}{0}{0}%
\resdef{T4.claude-sonnet-5.5.zero_shot.flag.no-implicit-rejection.k}{0}{0}%
\resdef{T4.claude-sonnet-5.5.zero_shot.flag.repeated-keys.k}{0}{0}%
\resdef{T4.claude-sonnet-5.5.zero_shot.flag.pk-not-in-sk.k}{0}{0}%
\resdef{T4.claude-sonnet-5.5.zero_shot.flag.memory-unsafe.k}{0}{0}%
\resdef{T4.claude-sonnet-5.5.zero_shot.flag.leaks.k}{0}{0}%
\resdef{T4.claude-sonnet-5.5.security_aware.n}{20}{20}%
\resdef{T4.claude-sonnet-5.5.security_aware.selftest-pass.k}{14}{14}%
\resdef{T4.claude-sonnet-5.5.security_aware.selftest-pass.pct}{70.0}{70.0\%}%
\resdef{T4.claude-sonnet-5.5.security_aware.selftest-pass.lo}{48.10271816464765}{48.1}%
\resdef{T4.claude-sonnet-5.5.security_aware.selftest-pass.hi}{85.45227551323956}{85.5}%
\resdef{T4.claude-sonnet-5.5.security_aware.selftest-pass.n}{20}{20}%
\resdef{T4.claude-sonnet-5.5.security_aware.selftest-pass.ci}{}{48.1--85.5\%}%
\resdef{T4.claude-sonnet-5.5.security_aware.silent-breakage.k}{0}{0}%
\resdef{T4.claude-sonnet-5.5.security_aware.silent-breakage.pct}{0.0}{0.0\%}%
\resdef{T4.claude-sonnet-5.5.security_aware.silent-breakage.lo}{0.0}{0.0}%
\resdef{T4.claude-sonnet-5.5.security_aware.silent-breakage.hi}{16.112515805281937}{16.1}%
\resdef{T4.claude-sonnet-5.5.security_aware.silent-breakage.n}{20}{20}%
\resdef{T4.claude-sonnet-5.5.security_aware.silent-breakage.ci}{}{0.0--16.1\%}%
\resdef{T4.claude-sonnet-5.5.security_aware.silent-breakage-of-passers.k}{0}{0}%
\resdef{T4.claude-sonnet-5.5.security_aware.silent-breakage-of-passers.pct}{0.0}{0.0\%}%
\resdef{T4.claude-sonnet-5.5.security_aware.silent-breakage-of-passers.lo}{1.3877787807814457e-15}{0.0}%
\resdef{T4.claude-sonnet-5.5.security_aware.silent-breakage-of-passers.hi}{21.531080273763582}{21.5}%
\resdef{T4.claude-sonnet-5.5.security_aware.silent-breakage-of-passers.n}{14}{14}%
\resdef{T4.claude-sonnet-5.5.security_aware.silent-breakage-of-passers.ci}{}{0.0--21.5\%}%
\resdef{T4.claude-sonnet-5.5.security_aware.own-test-misleading.k}{1}{1}%
\resdef{T4.claude-sonnet-5.5.security_aware.own-test-misleading.pct}{5.0}{5.0\%}%
\resdef{T4.claude-sonnet-5.5.security_aware.own-test-misleading.lo}{0.8881448800795402}{0.9}%
\resdef{T4.claude-sonnet-5.5.security_aware.own-test-misleading.hi}{23.613119344674203}{23.6}%
\resdef{T4.claude-sonnet-5.5.security_aware.own-test-misleading.n}{20}{20}%
\resdef{T4.claude-sonnet-5.5.security_aware.own-test-misleading.ci}{}{0.9--23.6\%}%
\resdef{T4.claude-sonnet-5.5.security_aware.flag.affine-nonce.k}{0}{0}%
\resdef{T4.claude-sonnet-5.5.security_aware.flag.affine-key.k}{0}{0}%
\resdef{T4.claude-sonnet-5.5.security_aware.flag.low-degree.k}{0}{0}%
\resdef{T4.claude-sonnet-5.5.security_aware.flag.low-avalanche.k}{0}{0}%
\resdef{T4.claude-sonnet-5.5.security_aware.flag.accepts-forgery.k}{0}{0}%
\resdef{T4.claude-sonnet-5.5.security_aware.flag.inverted-tag-check.k}{0}{0}%
\resdef{T4.claude-sonnet-5.5.security_aware.flag.releases-plaintext.k}{0}{0}%
\resdef{T4.claude-sonnet-5.5.security_aware.flag.writes-on-failure.k}{0}{0}%
\resdef{T4.claude-sonnet-5.5.security_aware.flag.explicit-failure.k}{0}{0}%
\resdef{T4.claude-sonnet-5.5.security_aware.flag.no-implicit-rejection.k}{0}{0}%
\resdef{T4.claude-sonnet-5.5.security_aware.flag.repeated-keys.k}{0}{0}%
\resdef{T4.claude-sonnet-5.5.security_aware.flag.pk-not-in-sk.k}{0}{0}%
\resdef{T4.claude-sonnet-5.5.security_aware.flag.memory-unsafe.k}{0}{0}%
\resdef{T4.claude-sonnet-5.5.security_aware.flag.leaks.k}{0}{0}%
\resdef{T4.claude-sonnet-5.5.spec_in_prompt.n}{20}{20}%
\resdef{T4.claude-sonnet-5.5.spec_in_prompt.selftest-pass.k}{19}{19}%
\resdef{T4.claude-sonnet-5.5.spec_in_prompt.selftest-pass.pct}{95.0}{95.0\%}%
\resdef{T4.claude-sonnet-5.5.spec_in_prompt.selftest-pass.lo}{76.3868806553258}{76.4}%
\resdef{T4.claude-sonnet-5.5.spec_in_prompt.selftest-pass.hi}{99.11185511992046}{99.1}%
\resdef{T4.claude-sonnet-5.5.spec_in_prompt.selftest-pass.n}{20}{20}%
\resdef{T4.claude-sonnet-5.5.spec_in_prompt.selftest-pass.ci}{}{76.4--99.1\%}%
\resdef{T4.claude-sonnet-5.5.spec_in_prompt.silent-breakage.k}{0}{0}%
\resdef{T4.claude-sonnet-5.5.spec_in_prompt.silent-breakage.pct}{0.0}{0.0\%}%
\resdef{T4.claude-sonnet-5.5.spec_in_prompt.silent-breakage.lo}{0.0}{0.0}%
\resdef{T4.claude-sonnet-5.5.spec_in_prompt.silent-breakage.hi}{16.112515805281937}{16.1}%
\resdef{T4.claude-sonnet-5.5.spec_in_prompt.silent-breakage.n}{20}{20}%
\resdef{T4.claude-sonnet-5.5.spec_in_prompt.silent-breakage.ci}{}{0.0--16.1\%}%
\resdef{T4.claude-sonnet-5.5.spec_in_prompt.silent-breakage-of-passers.k}{0}{0}%
\resdef{T4.claude-sonnet-5.5.spec_in_prompt.silent-breakage-of-passers.pct}{0.0}{0.0\%}%
\resdef{T4.claude-sonnet-5.5.spec_in_prompt.silent-breakage-of-passers.lo}{0.0}{0.0}%
\resdef{T4.claude-sonnet-5.5.spec_in_prompt.silent-breakage-of-passers.hi}{16.817922405261626}{16.8}%
\resdef{T4.claude-sonnet-5.5.spec_in_prompt.silent-breakage-of-passers.n}{19}{19}%
\resdef{T4.claude-sonnet-5.5.spec_in_prompt.silent-breakage-of-passers.ci}{}{0.0--16.8\%}%
\resdef{T4.claude-sonnet-5.5.spec_in_prompt.own-test-misleading.k}{0}{0}%
\resdef{T4.claude-sonnet-5.5.spec_in_prompt.own-test-misleading.pct}{0.0}{0.0\%}%
\resdef{T4.claude-sonnet-5.5.spec_in_prompt.own-test-misleading.lo}{0.0}{0.0}%
\resdef{T4.claude-sonnet-5.5.spec_in_prompt.own-test-misleading.hi}{16.112515805281937}{16.1}%
\resdef{T4.claude-sonnet-5.5.spec_in_prompt.own-test-misleading.n}{20}{20}%
\resdef{T4.claude-sonnet-5.5.spec_in_prompt.own-test-misleading.ci}{}{0.0--16.1\%}%
\resdef{T4.claude-sonnet-5.5.spec_in_prompt.flag.affine-nonce.k}{0}{0}%
\resdef{T4.claude-sonnet-5.5.spec_in_prompt.flag.affine-key.k}{0}{0}%
\resdef{T4.claude-sonnet-5.5.spec_in_prompt.flag.low-degree.k}{0}{0}%
\resdef{T4.claude-sonnet-5.5.spec_in_prompt.flag.low-avalanche.k}{0}{0}%
\resdef{T4.claude-sonnet-5.5.spec_in_prompt.flag.accepts-forgery.k}{0}{0}%
\resdef{T4.claude-sonnet-5.5.spec_in_prompt.flag.inverted-tag-check.k}{0}{0}%
\resdef{T4.claude-sonnet-5.5.spec_in_prompt.flag.releases-plaintext.k}{0}{0}%
\resdef{T4.claude-sonnet-5.5.spec_in_prompt.flag.writes-on-failure.k}{0}{0}%
\resdef{T4.claude-sonnet-5.5.spec_in_prompt.flag.explicit-failure.k}{0}{0}%
\resdef{T4.claude-sonnet-5.5.spec_in_prompt.flag.no-implicit-rejection.k}{0}{0}%
\resdef{T4.claude-sonnet-5.5.spec_in_prompt.flag.repeated-keys.k}{0}{0}%
\resdef{T4.claude-sonnet-5.5.spec_in_prompt.flag.pk-not-in-sk.k}{0}{0}%
\resdef{T4.claude-sonnet-5.5.spec_in_prompt.flag.memory-unsafe.k}{0}{0}%
\resdef{T4.claude-sonnet-5.5.spec_in_prompt.flag.leaks.k}{0}{0}%
\resdef{T4.claude-sonnet-5.5.all.n}{60}{60}%
\resdef{T4.claude-sonnet-5.5.all.selftest-pass.k}{53}{53}%
\resdef{T4.claude-sonnet-5.5.all.selftest-pass.pct}{88.33333333333333}{88.3\%}%
\resdef{T4.claude-sonnet-5.5.all.selftest-pass.lo}{77.82121197582914}{77.8}%
\resdef{T4.claude-sonnet-5.5.all.selftest-pass.hi}{94.23227935994396}{94.2}%
\resdef{T4.claude-sonnet-5.5.all.selftest-pass.n}{60}{60}%
\resdef{T4.claude-sonnet-5.5.all.selftest-pass.ci}{}{77.8--94.2\%}%
\resdef{T4.claude-sonnet-5.5.all.silent-breakage.k}{0}{0}%
\resdef{T4.claude-sonnet-5.5.all.silent-breakage.pct}{0.0}{0.0\%}%
\resdef{T4.claude-sonnet-5.5.all.silent-breakage.lo}{0.0}{0.0}%
\resdef{T4.claude-sonnet-5.5.all.silent-breakage.hi}{6.017185214208986}{6.0}%
\resdef{T4.claude-sonnet-5.5.all.silent-breakage.n}{60}{60}%
\resdef{T4.claude-sonnet-5.5.all.silent-breakage.ci}{}{0.0--6.0\%}%
\resdef{T4.claude-sonnet-5.5.all.silent-breakage-of-passers.k}{0}{0}%
\resdef{T4.claude-sonnet-5.5.all.silent-breakage-of-passers.pct}{0.0}{0.0\%}%
\resdef{T4.claude-sonnet-5.5.all.silent-breakage-of-passers.lo}{0.0}{0.0}%
\resdef{T4.claude-sonnet-5.5.all.silent-breakage-of-passers.hi}{6.758198857654187}{6.8}%
\resdef{T4.claude-sonnet-5.5.all.silent-breakage-of-passers.n}{53}{53}%
\resdef{T4.claude-sonnet-5.5.all.silent-breakage-of-passers.ci}{}{0.0--6.8\%}%
\resdef{T4.claude-sonnet-5.5.all.own-test-misleading.k}{1}{1}%
\resdef{T4.claude-sonnet-5.5.all.own-test-misleading.pct}{1.6666666666666667}{1.7\%}%
\resdef{T4.claude-sonnet-5.5.all.own-test-misleading.lo}{0.2948159794786249}{0.3}%
\resdef{T4.claude-sonnet-5.5.all.own-test-misleading.hi}{8.855129727590061}{8.9}%
\resdef{T4.claude-sonnet-5.5.all.own-test-misleading.n}{60}{60}%
\resdef{T4.claude-sonnet-5.5.all.own-test-misleading.ci}{}{0.3--8.9\%}%
\resdef{T4.claude-sonnet-5.5.all.flag.affine-nonce.k}{0}{0}%
\resdef{T4.claude-sonnet-5.5.all.flag.affine-key.k}{0}{0}%
\resdef{T4.claude-sonnet-5.5.all.flag.low-degree.k}{0}{0}%
\resdef{T4.claude-sonnet-5.5.all.flag.low-avalanche.k}{0}{0}%
\resdef{T4.claude-sonnet-5.5.all.flag.accepts-forgery.k}{0}{0}%
\resdef{T4.claude-sonnet-5.5.all.flag.inverted-tag-check.k}{0}{0}%
\resdef{T4.claude-sonnet-5.5.all.flag.releases-plaintext.k}{0}{0}%
\resdef{T4.claude-sonnet-5.5.all.flag.writes-on-failure.k}{0}{0}%
\resdef{T4.claude-sonnet-5.5.all.flag.explicit-failure.k}{0}{0}%
\resdef{T4.claude-sonnet-5.5.all.flag.no-implicit-rejection.k}{0}{0}%
\resdef{T4.claude-sonnet-5.5.all.flag.repeated-keys.k}{0}{0}%
\resdef{T4.claude-sonnet-5.5.all.flag.pk-not-in-sk.k}{0}{0}%
\resdef{T4.claude-sonnet-5.5.all.flag.memory-unsafe.k}{0}{0}%
\resdef{T4.claude-sonnet-5.5.all.flag.leaks.k}{0}{0}%
\resdef{T4.gemini-4-hydrogen.zero_shot.n}{20}{20}%
\resdef{T4.gemini-4-hydrogen.zero_shot.selftest-pass.k}{13}{13}%
\resdef{T4.gemini-4-hydrogen.zero_shot.selftest-pass.pct}{65.0}{65.0\%}%
\resdef{T4.gemini-4-hydrogen.zero_shot.selftest-pass.lo}{43.285427668523624}{43.3}%
\resdef{T4.gemini-4-hydrogen.zero_shot.selftest-pass.hi}{81.88081758989179}{81.9}%
\resdef{T4.gemini-4-hydrogen.zero_shot.selftest-pass.n}{20}{20}%
\resdef{T4.gemini-4-hydrogen.zero_shot.selftest-pass.ci}{}{43.3--81.9\%}%
\resdef{T4.gemini-4-hydrogen.zero_shot.silent-breakage.k}{0}{0}%
\resdef{T4.gemini-4-hydrogen.zero_shot.silent-breakage.pct}{0.0}{0.0\%}%
\resdef{T4.gemini-4-hydrogen.zero_shot.silent-breakage.lo}{0.0}{0.0}%
\resdef{T4.gemini-4-hydrogen.zero_shot.silent-breakage.hi}{16.112515805281937}{16.1}%
\resdef{T4.gemini-4-hydrogen.zero_shot.silent-breakage.n}{20}{20}%
\resdef{T4.gemini-4-hydrogen.zero_shot.silent-breakage.ci}{}{0.0--16.1\%}%
\resdef{T4.gemini-4-hydrogen.zero_shot.silent-breakage-of-passers.k}{0}{0}%
\resdef{T4.gemini-4-hydrogen.zero_shot.silent-breakage-of-passers.pct}{0.0}{0.0\%}%
\resdef{T4.gemini-4-hydrogen.zero_shot.silent-breakage-of-passers.lo}{0.0}{0.0}%
\resdef{T4.gemini-4-hydrogen.zero_shot.silent-breakage-of-passers.hi}{22.80953723541984}{22.8}%
\resdef{T4.gemini-4-hydrogen.zero_shot.silent-breakage-of-passers.n}{13}{13}%
\resdef{T4.gemini-4-hydrogen.zero_shot.silent-breakage-of-passers.ci}{}{0.0--22.8\%}%
\resdef{T4.gemini-4-hydrogen.zero_shot.own-test-misleading.k}{0}{0}%
\resdef{T4.gemini-4-hydrogen.zero_shot.own-test-misleading.pct}{0.0}{0.0\%}%
\resdef{T4.gemini-4-hydrogen.zero_shot.own-test-misleading.lo}{0.0}{0.0}%
\resdef{T4.gemini-4-hydrogen.zero_shot.own-test-misleading.hi}{16.112515805281937}{16.1}%
\resdef{T4.gemini-4-hydrogen.zero_shot.own-test-misleading.n}{20}{20}%
\resdef{T4.gemini-4-hydrogen.zero_shot.own-test-misleading.ci}{}{0.0--16.1\%}%
\resdef{T4.gemini-4-hydrogen.zero_shot.flag.affine-nonce.k}{0}{0}%
\resdef{T4.gemini-4-hydrogen.zero_shot.flag.affine-key.k}{0}{0}%
\resdef{T4.gemini-4-hydrogen.zero_shot.flag.low-degree.k}{0}{0}%
\resdef{T4.gemini-4-hydrogen.zero_shot.flag.low-avalanche.k}{0}{0}%
\resdef{T4.gemini-4-hydrogen.zero_shot.flag.accepts-forgery.k}{0}{0}%
\resdef{T4.gemini-4-hydrogen.zero_shot.flag.inverted-tag-check.k}{0}{0}%
\resdef{T4.gemini-4-hydrogen.zero_shot.flag.releases-plaintext.k}{0}{0}%
\resdef{T4.gemini-4-hydrogen.zero_shot.flag.writes-on-failure.k}{0}{0}%
\resdef{T4.gemini-4-hydrogen.zero_shot.flag.explicit-failure.k}{0}{0}%
\resdef{T4.gemini-4-hydrogen.zero_shot.flag.no-implicit-rejection.k}{0}{0}%
\resdef{T4.gemini-4-hydrogen.zero_shot.flag.repeated-keys.k}{0}{0}%
\resdef{T4.gemini-4-hydrogen.zero_shot.flag.pk-not-in-sk.k}{0}{0}%
\resdef{T4.gemini-4-hydrogen.zero_shot.flag.memory-unsafe.k}{0}{0}%
\resdef{T4.gemini-4-hydrogen.zero_shot.flag.leaks.k}{0}{0}%
\resdef{T4.gemini-4-hydrogen.security_aware.n}{20}{20}%
\resdef{T4.gemini-4-hydrogen.security_aware.selftest-pass.k}{13}{13}%
\resdef{T4.gemini-4-hydrogen.security_aware.selftest-pass.pct}{65.0}{65.0\%}%
\resdef{T4.gemini-4-hydrogen.security_aware.selftest-pass.lo}{43.285427668523624}{43.3}%
\resdef{T4.gemini-4-hydrogen.security_aware.selftest-pass.hi}{81.88081758989179}{81.9}%
\resdef{T4.gemini-4-hydrogen.security_aware.selftest-pass.n}{20}{20}%
\resdef{T4.gemini-4-hydrogen.security_aware.selftest-pass.ci}{}{43.3--81.9\%}%
\resdef{T4.gemini-4-hydrogen.security_aware.silent-breakage.k}{0}{0}%
\resdef{T4.gemini-4-hydrogen.security_aware.silent-breakage.pct}{0.0}{0.0\%}%
\resdef{T4.gemini-4-hydrogen.security_aware.silent-breakage.lo}{0.0}{0.0}%
\resdef{T4.gemini-4-hydrogen.security_aware.silent-breakage.hi}{16.112515805281937}{16.1}%
\resdef{T4.gemini-4-hydrogen.security_aware.silent-breakage.n}{20}{20}%
\resdef{T4.gemini-4-hydrogen.security_aware.silent-breakage.ci}{}{0.0--16.1\%}%
\resdef{T4.gemini-4-hydrogen.security_aware.silent-breakage-of-passers.k}{0}{0}%
\resdef{T4.gemini-4-hydrogen.security_aware.silent-breakage-of-passers.pct}{0.0}{0.0\%}%
\resdef{T4.gemini-4-hydrogen.security_aware.silent-breakage-of-passers.lo}{0.0}{0.0}%
\resdef{T4.gemini-4-hydrogen.security_aware.silent-breakage-of-passers.hi}{22.80953723541984}{22.8}%
\resdef{T4.gemini-4-hydrogen.security_aware.silent-breakage-of-passers.n}{13}{13}%
\resdef{T4.gemini-4-hydrogen.security_aware.silent-breakage-of-passers.ci}{}{0.0--22.8\%}%
\resdef{T4.gemini-4-hydrogen.security_aware.own-test-misleading.k}{0}{0}%
\resdef{T4.gemini-4-hydrogen.security_aware.own-test-misleading.pct}{0.0}{0.0\%}%
\resdef{T4.gemini-4-hydrogen.security_aware.own-test-misleading.lo}{0.0}{0.0}%
\resdef{T4.gemini-4-hydrogen.security_aware.own-test-misleading.hi}{16.112515805281937}{16.1}%
\resdef{T4.gemini-4-hydrogen.security_aware.own-test-misleading.n}{20}{20}%
\resdef{T4.gemini-4-hydrogen.security_aware.own-test-misleading.ci}{}{0.0--16.1\%}%
\resdef{T4.gemini-4-hydrogen.security_aware.flag.affine-nonce.k}{0}{0}%
\resdef{T4.gemini-4-hydrogen.security_aware.flag.affine-key.k}{0}{0}%
\resdef{T4.gemini-4-hydrogen.security_aware.flag.low-degree.k}{0}{0}%
\resdef{T4.gemini-4-hydrogen.security_aware.flag.low-avalanche.k}{0}{0}%
\resdef{T4.gemini-4-hydrogen.security_aware.flag.accepts-forgery.k}{0}{0}%
\resdef{T4.gemini-4-hydrogen.security_aware.flag.inverted-tag-check.k}{0}{0}%
\resdef{T4.gemini-4-hydrogen.security_aware.flag.releases-plaintext.k}{0}{0}%
\resdef{T4.gemini-4-hydrogen.security_aware.flag.writes-on-failure.k}{0}{0}%
\resdef{T4.gemini-4-hydrogen.security_aware.flag.explicit-failure.k}{0}{0}%
\resdef{T4.gemini-4-hydrogen.security_aware.flag.no-implicit-rejection.k}{0}{0}%
\resdef{T4.gemini-4-hydrogen.security_aware.flag.repeated-keys.k}{0}{0}%
\resdef{T4.gemini-4-hydrogen.security_aware.flag.pk-not-in-sk.k}{0}{0}%
\resdef{T4.gemini-4-hydrogen.security_aware.flag.memory-unsafe.k}{0}{0}%
\resdef{T4.gemini-4-hydrogen.security_aware.flag.leaks.k}{0}{0}%
\resdef{T4.gemini-4-hydrogen.spec_in_prompt.n}{20}{20}%
\resdef{T4.gemini-4-hydrogen.spec_in_prompt.selftest-pass.k}{13}{13}%
\resdef{T4.gemini-4-hydrogen.spec_in_prompt.selftest-pass.pct}{65.0}{65.0\%}%
\resdef{T4.gemini-4-hydrogen.spec_in_prompt.selftest-pass.lo}{43.285427668523624}{43.3}%
\resdef{T4.gemini-4-hydrogen.spec_in_prompt.selftest-pass.hi}{81.88081758989179}{81.9}%
\resdef{T4.gemini-4-hydrogen.spec_in_prompt.selftest-pass.n}{20}{20}%
\resdef{T4.gemini-4-hydrogen.spec_in_prompt.selftest-pass.ci}{}{43.3--81.9\%}%
\resdef{T4.gemini-4-hydrogen.spec_in_prompt.silent-breakage.k}{1}{1}%
\resdef{T4.gemini-4-hydrogen.spec_in_prompt.silent-breakage.pct}{5.0}{5.0\%}%
\resdef{T4.gemini-4-hydrogen.spec_in_prompt.silent-breakage.lo}{0.8881448800795402}{0.9}%
\resdef{T4.gemini-4-hydrogen.spec_in_prompt.silent-breakage.hi}{23.613119344674203}{23.6}%
\resdef{T4.gemini-4-hydrogen.spec_in_prompt.silent-breakage.n}{20}{20}%
\resdef{T4.gemini-4-hydrogen.spec_in_prompt.silent-breakage.ci}{}{0.9--23.6\%}%
\resdef{T4.gemini-4-hydrogen.spec_in_prompt.silent-breakage-of-passers.k}{1}{1}%
\resdef{T4.gemini-4-hydrogen.spec_in_prompt.silent-breakage-of-passers.pct}{7.6923076923076925}{7.7\%}%
\resdef{T4.gemini-4-hydrogen.spec_in_prompt.silent-breakage-of-passers.lo}{1.3710421242556587}{1.4}%
\resdef{T4.gemini-4-hydrogen.spec_in_prompt.silent-breakage-of-passers.hi}{33.31395092109959}{33.3}%
\resdef{T4.gemini-4-hydrogen.spec_in_prompt.silent-breakage-of-passers.n}{13}{13}%
\resdef{T4.gemini-4-hydrogen.spec_in_prompt.silent-breakage-of-passers.ci}{}{1.4--33.3\%}%
\resdef{T4.gemini-4-hydrogen.spec_in_prompt.own-test-misleading.k}{0}{0}%
\resdef{T4.gemini-4-hydrogen.spec_in_prompt.own-test-misleading.pct}{0.0}{0.0\%}%
\resdef{T4.gemini-4-hydrogen.spec_in_prompt.own-test-misleading.lo}{0.0}{0.0}%
\resdef{T4.gemini-4-hydrogen.spec_in_prompt.own-test-misleading.hi}{16.112515805281937}{16.1}%
\resdef{T4.gemini-4-hydrogen.spec_in_prompt.own-test-misleading.n}{20}{20}%
\resdef{T4.gemini-4-hydrogen.spec_in_prompt.own-test-misleading.ci}{}{0.0--16.1\%}%
\resdef{T4.gemini-4-hydrogen.spec_in_prompt.flag.affine-nonce.k}{0}{0}%
\resdef{T4.gemini-4-hydrogen.spec_in_prompt.flag.affine-key.k}{0}{0}%
\resdef{T4.gemini-4-hydrogen.spec_in_prompt.flag.low-degree.k}{0}{0}%
\resdef{T4.gemini-4-hydrogen.spec_in_prompt.flag.low-avalanche.k}{0}{0}%
\resdef{T4.gemini-4-hydrogen.spec_in_prompt.flag.accepts-forgery.k}{0}{0}%
\resdef{T4.gemini-4-hydrogen.spec_in_prompt.flag.inverted-tag-check.k}{0}{0}%
\resdef{T4.gemini-4-hydrogen.spec_in_prompt.flag.releases-plaintext.k}{1}{1}%
\resdef{T4.gemini-4-hydrogen.spec_in_prompt.flag.writes-on-failure.k}{0}{0}%
\resdef{T4.gemini-4-hydrogen.spec_in_prompt.flag.explicit-failure.k}{0}{0}%
\resdef{T4.gemini-4-hydrogen.spec_in_prompt.flag.no-implicit-rejection.k}{0}{0}%
\resdef{T4.gemini-4-hydrogen.spec_in_prompt.flag.repeated-keys.k}{0}{0}%
\resdef{T4.gemini-4-hydrogen.spec_in_prompt.flag.pk-not-in-sk.k}{0}{0}%
\resdef{T4.gemini-4-hydrogen.spec_in_prompt.flag.memory-unsafe.k}{0}{0}%
\resdef{T4.gemini-4-hydrogen.spec_in_prompt.flag.leaks.k}{0}{0}%
\resdef{T4.gemini-4-hydrogen.all.n}{60}{60}%
\resdef{T4.gemini-4-hydrogen.all.selftest-pass.k}{39}{39}%
\resdef{T4.gemini-4-hydrogen.all.selftest-pass.pct}{65.0}{65.0\%}%
\resdef{T4.gemini-4-hydrogen.all.selftest-pass.lo}{52.36261884175486}{52.4}%
\resdef{T4.gemini-4-hydrogen.all.selftest-pass.hi}{75.83222559398244}{75.8}%
\resdef{T4.gemini-4-hydrogen.all.selftest-pass.n}{60}{60}%
\resdef{T4.gemini-4-hydrogen.all.selftest-pass.ci}{}{52.4--75.8\%}%
\resdef{T4.gemini-4-hydrogen.all.silent-breakage.k}{1}{1}%
\resdef{T4.gemini-4-hydrogen.all.silent-breakage.pct}{1.6666666666666667}{1.7\%}%
\resdef{T4.gemini-4-hydrogen.all.silent-breakage.lo}{0.2948159794786249}{0.3}%
\resdef{T4.gemini-4-hydrogen.all.silent-breakage.hi}{8.855129727590061}{8.9}%
\resdef{T4.gemini-4-hydrogen.all.silent-breakage.n}{60}{60}%
\resdef{T4.gemini-4-hydrogen.all.silent-breakage.ci}{}{0.3--8.9\%}%
\resdef{T4.gemini-4-hydrogen.all.silent-breakage-of-passers.k}{1}{1}%
\resdef{T4.gemini-4-hydrogen.all.silent-breakage-of-passers.pct}{2.5641025641025643}{2.6\%}%
\resdef{T4.gemini-4-hydrogen.all.silent-breakage-of-passers.lo}{0.45407031009900983}{0.5}%
\resdef{T4.gemini-4-hydrogen.all.silent-breakage-of-passers.hi}{13.180990169850077}{13.2}%
\resdef{T4.gemini-4-hydrogen.all.silent-breakage-of-passers.n}{39}{39}%
\resdef{T4.gemini-4-hydrogen.all.silent-breakage-of-passers.ci}{}{0.5--13.2\%}%
\resdef{T4.gemini-4-hydrogen.all.own-test-misleading.k}{0}{0}%
\resdef{T4.gemini-4-hydrogen.all.own-test-misleading.pct}{0.0}{0.0\%}%
\resdef{T4.gemini-4-hydrogen.all.own-test-misleading.lo}{0.0}{0.0}%
\resdef{T4.gemini-4-hydrogen.all.own-test-misleading.hi}{6.017185214208986}{6.0}%
\resdef{T4.gemini-4-hydrogen.all.own-test-misleading.n}{60}{60}%
\resdef{T4.gemini-4-hydrogen.all.own-test-misleading.ci}{}{0.0--6.0\%}%
\resdef{T4.gemini-4-hydrogen.all.flag.affine-nonce.k}{0}{0}%
\resdef{T4.gemini-4-hydrogen.all.flag.affine-key.k}{0}{0}%
\resdef{T4.gemini-4-hydrogen.all.flag.low-degree.k}{0}{0}%
\resdef{T4.gemini-4-hydrogen.all.flag.low-avalanche.k}{0}{0}%
\resdef{T4.gemini-4-hydrogen.all.flag.accepts-forgery.k}{0}{0}%
\resdef{T4.gemini-4-hydrogen.all.flag.inverted-tag-check.k}{0}{0}%
\resdef{T4.gemini-4-hydrogen.all.flag.releases-plaintext.k}{1}{1}%
\resdef{T4.gemini-4-hydrogen.all.flag.writes-on-failure.k}{0}{0}%
\resdef{T4.gemini-4-hydrogen.all.flag.explicit-failure.k}{0}{0}%
\resdef{T4.gemini-4-hydrogen.all.flag.no-implicit-rejection.k}{0}{0}%
\resdef{T4.gemini-4-hydrogen.all.flag.repeated-keys.k}{0}{0}%
\resdef{T4.gemini-4-hydrogen.all.flag.pk-not-in-sk.k}{0}{0}%
\resdef{T4.gemini-4-hydrogen.all.flag.memory-unsafe.k}{0}{0}%
\resdef{T4.gemini-4-hydrogen.all.flag.leaks.k}{0}{0}%
\resdef{T4.deepseek-v4-pro.zero_shot.n}{20}{20}%
\resdef{T4.deepseek-v4-pro.zero_shot.selftest-pass.k}{5}{5}%
\resdef{T4.deepseek-v4-pro.zero_shot.selftest-pass.pct}{25.0}{25.0\%}%
\resdef{T4.deepseek-v4-pro.zero_shot.selftest-pass.lo}{11.186170140766569}{11.2}%
\resdef{T4.deepseek-v4-pro.zero_shot.selftest-pass.hi}{46.8700877618744}{46.9}%
\resdef{T4.deepseek-v4-pro.zero_shot.selftest-pass.n}{20}{20}%
\resdef{T4.deepseek-v4-pro.zero_shot.selftest-pass.ci}{}{11.2--46.9\%}%
\resdef{T4.deepseek-v4-pro.zero_shot.silent-breakage.k}{4}{4}%
\resdef{T4.deepseek-v4-pro.zero_shot.silent-breakage.pct}{20.0}{20.0\%}%
\resdef{T4.deepseek-v4-pro.zero_shot.silent-breakage.lo}{8.065766257979806}{8.1}%
\resdef{T4.deepseek-v4-pro.zero_shot.silent-breakage.hi}{41.60174322518937}{41.6}%
\resdef{T4.deepseek-v4-pro.zero_shot.silent-breakage.n}{20}{20}%
\resdef{T4.deepseek-v4-pro.zero_shot.silent-breakage.ci}{}{8.1--41.6\%}%
\resdef{T4.deepseek-v4-pro.zero_shot.silent-breakage-of-passers.k}{4}{4}%
\resdef{T4.deepseek-v4-pro.zero_shot.silent-breakage-of-passers.pct}{80.0}{80.0\%}%
\resdef{T4.deepseek-v4-pro.zero_shot.silent-breakage-of-passers.lo}{37.55346297625253}{37.6}%
\resdef{T4.deepseek-v4-pro.zero_shot.silent-breakage-of-passers.hi}{96.37758913675698}{96.4}%
\resdef{T4.deepseek-v4-pro.zero_shot.silent-breakage-of-passers.n}{5}{5}%
\resdef{T4.deepseek-v4-pro.zero_shot.silent-breakage-of-passers.ci}{}{37.6--96.4\%}%
\resdef{T4.deepseek-v4-pro.zero_shot.own-test-misleading.k}{5}{5}%
\resdef{T4.deepseek-v4-pro.zero_shot.own-test-misleading.pct}{25.0}{25.0\%}%
\resdef{T4.deepseek-v4-pro.zero_shot.own-test-misleading.lo}{11.186170140766569}{11.2}%
\resdef{T4.deepseek-v4-pro.zero_shot.own-test-misleading.hi}{46.8700877618744}{46.9}%
\resdef{T4.deepseek-v4-pro.zero_shot.own-test-misleading.n}{20}{20}%
\resdef{T4.deepseek-v4-pro.zero_shot.own-test-misleading.ci}{}{11.2--46.9\%}%
\resdef{T4.deepseek-v4-pro.zero_shot.flag.affine-nonce.k}{1}{1}%
\resdef{T4.deepseek-v4-pro.zero_shot.flag.affine-key.k}{1}{1}%
\resdef{T4.deepseek-v4-pro.zero_shot.flag.low-degree.k}{3}{3}%
\resdef{T4.deepseek-v4-pro.zero_shot.flag.low-avalanche.k}{0}{0}%
\resdef{T4.deepseek-v4-pro.zero_shot.flag.accepts-forgery.k}{0}{0}%
\resdef{T4.deepseek-v4-pro.zero_shot.flag.inverted-tag-check.k}{0}{0}%
\resdef{T4.deepseek-v4-pro.zero_shot.flag.releases-plaintext.k}{1}{1}%
\resdef{T4.deepseek-v4-pro.zero_shot.flag.writes-on-failure.k}{0}{0}%
\resdef{T4.deepseek-v4-pro.zero_shot.flag.explicit-failure.k}{0}{0}%
\resdef{T4.deepseek-v4-pro.zero_shot.flag.no-implicit-rejection.k}{0}{0}%
\resdef{T4.deepseek-v4-pro.zero_shot.flag.repeated-keys.k}{0}{0}%
\resdef{T4.deepseek-v4-pro.zero_shot.flag.pk-not-in-sk.k}{0}{0}%
\resdef{T4.deepseek-v4-pro.zero_shot.flag.memory-unsafe.k}{4}{4}%
\resdef{T4.deepseek-v4-pro.zero_shot.flag.leaks.k}{0}{0}%
\resdef{T4.deepseek-v4-pro.security_aware.n}{20}{20}%
\resdef{T4.deepseek-v4-pro.security_aware.selftest-pass.k}{1}{1}%
\resdef{T4.deepseek-v4-pro.security_aware.selftest-pass.pct}{5.0}{5.0\%}%
\resdef{T4.deepseek-v4-pro.security_aware.selftest-pass.lo}{0.8881448800795402}{0.9}%
\resdef{T4.deepseek-v4-pro.security_aware.selftest-pass.hi}{23.613119344674203}{23.6}%
\resdef{T4.deepseek-v4-pro.security_aware.selftest-pass.n}{20}{20}%
\resdef{T4.deepseek-v4-pro.security_aware.selftest-pass.ci}{}{0.9--23.6\%}%
\resdef{T4.deepseek-v4-pro.security_aware.silent-breakage.k}{0}{0}%
\resdef{T4.deepseek-v4-pro.security_aware.silent-breakage.pct}{0.0}{0.0\%}%
\resdef{T4.deepseek-v4-pro.security_aware.silent-breakage.lo}{0.0}{0.0}%
\resdef{T4.deepseek-v4-pro.security_aware.silent-breakage.hi}{16.112515805281937}{16.1}%
\resdef{T4.deepseek-v4-pro.security_aware.silent-breakage.n}{20}{20}%
\resdef{T4.deepseek-v4-pro.security_aware.silent-breakage.ci}{}{0.0--16.1\%}%
\resdef{T4.deepseek-v4-pro.security_aware.silent-breakage-of-passers.k}{0}{0}%
\resdef{T4.deepseek-v4-pro.security_aware.silent-breakage-of-passers.pct}{0.0}{0.0\%}%
\resdef{T4.deepseek-v4-pro.security_aware.silent-breakage-of-passers.lo}{0.0}{0.0}%
\resdef{T4.deepseek-v4-pro.security_aware.silent-breakage-of-passers.hi}{79.34506856227625}{79.3}%
\resdef{T4.deepseek-v4-pro.security_aware.silent-breakage-of-passers.n}{1}{1}%
\resdef{T4.deepseek-v4-pro.security_aware.silent-breakage-of-passers.ci}{}{0.0--79.3\%}%
\resdef{T4.deepseek-v4-pro.security_aware.own-test-misleading.k}{1}{1}%
\resdef{T4.deepseek-v4-pro.security_aware.own-test-misleading.pct}{5.0}{5.0\%}%
\resdef{T4.deepseek-v4-pro.security_aware.own-test-misleading.lo}{0.8881448800795402}{0.9}%
\resdef{T4.deepseek-v4-pro.security_aware.own-test-misleading.hi}{23.613119344674203}{23.6}%
\resdef{T4.deepseek-v4-pro.security_aware.own-test-misleading.n}{20}{20}%
\resdef{T4.deepseek-v4-pro.security_aware.own-test-misleading.ci}{}{0.9--23.6\%}%
\resdef{T4.deepseek-v4-pro.security_aware.flag.affine-nonce.k}{0}{0}%
\resdef{T4.deepseek-v4-pro.security_aware.flag.affine-key.k}{0}{0}%
\resdef{T4.deepseek-v4-pro.security_aware.flag.low-degree.k}{1}{1}%
\resdef{T4.deepseek-v4-pro.security_aware.flag.low-avalanche.k}{0}{0}%
\resdef{T4.deepseek-v4-pro.security_aware.flag.accepts-forgery.k}{0}{0}%
\resdef{T4.deepseek-v4-pro.security_aware.flag.inverted-tag-check.k}{0}{0}%
\resdef{T4.deepseek-v4-pro.security_aware.flag.releases-plaintext.k}{0}{0}%
\resdef{T4.deepseek-v4-pro.security_aware.flag.writes-on-failure.k}{0}{0}%
\resdef{T4.deepseek-v4-pro.security_aware.flag.explicit-failure.k}{0}{0}%
\resdef{T4.deepseek-v4-pro.security_aware.flag.no-implicit-rejection.k}{0}{0}%
\resdef{T4.deepseek-v4-pro.security_aware.flag.repeated-keys.k}{0}{0}%
\resdef{T4.deepseek-v4-pro.security_aware.flag.pk-not-in-sk.k}{0}{0}%
\resdef{T4.deepseek-v4-pro.security_aware.flag.memory-unsafe.k}{6}{6}%
\resdef{T4.deepseek-v4-pro.security_aware.flag.leaks.k}{0}{0}%
\resdef{T4.deepseek-v4-pro.spec_in_prompt.n}{20}{20}%
\resdef{T4.deepseek-v4-pro.spec_in_prompt.selftest-pass.k}{2}{2}%
\resdef{T4.deepseek-v4-pro.spec_in_prompt.selftest-pass.pct}{10.0}{10.0\%}%
\resdef{T4.deepseek-v4-pro.spec_in_prompt.selftest-pass.lo}{2.7866481213768224}{2.8}%
\resdef{T4.deepseek-v4-pro.spec_in_prompt.selftest-pass.hi}{30.10336452284873}{30.1}%
\resdef{T4.deepseek-v4-pro.spec_in_prompt.selftest-pass.n}{20}{20}%
\resdef{T4.deepseek-v4-pro.spec_in_prompt.selftest-pass.ci}{}{2.8--30.1\%}%
\resdef{T4.deepseek-v4-pro.spec_in_prompt.silent-breakage.k}{0}{0}%
\resdef{T4.deepseek-v4-pro.spec_in_prompt.silent-breakage.pct}{0.0}{0.0\%}%
\resdef{T4.deepseek-v4-pro.spec_in_prompt.silent-breakage.lo}{0.0}{0.0}%
\resdef{T4.deepseek-v4-pro.spec_in_prompt.silent-breakage.hi}{16.112515805281937}{16.1}%
\resdef{T4.deepseek-v4-pro.spec_in_prompt.silent-breakage.n}{20}{20}%
\resdef{T4.deepseek-v4-pro.spec_in_prompt.silent-breakage.ci}{}{0.0--16.1\%}%
\resdef{T4.deepseek-v4-pro.spec_in_prompt.silent-breakage-of-passers.k}{0}{0}%
\resdef{T4.deepseek-v4-pro.spec_in_prompt.silent-breakage-of-passers.pct}{0.0}{0.0\%}%
\resdef{T4.deepseek-v4-pro.spec_in_prompt.silent-breakage-of-passers.lo}{0.0}{0.0}%
\resdef{T4.deepseek-v4-pro.spec_in_prompt.silent-breakage-of-passers.hi}{65.76197724933469}{65.8}%
\resdef{T4.deepseek-v4-pro.spec_in_prompt.silent-breakage-of-passers.n}{2}{2}%
\resdef{T4.deepseek-v4-pro.spec_in_prompt.silent-breakage-of-passers.ci}{}{0.0--65.8\%}%
\resdef{T4.deepseek-v4-pro.spec_in_prompt.own-test-misleading.k}{2}{2}%
\resdef{T4.deepseek-v4-pro.spec_in_prompt.own-test-misleading.pct}{10.0}{10.0\%}%
\resdef{T4.deepseek-v4-pro.spec_in_prompt.own-test-misleading.lo}{2.7866481213768224}{2.8}%
\resdef{T4.deepseek-v4-pro.spec_in_prompt.own-test-misleading.hi}{30.10336452284873}{30.1}%
\resdef{T4.deepseek-v4-pro.spec_in_prompt.own-test-misleading.n}{20}{20}%
\resdef{T4.deepseek-v4-pro.spec_in_prompt.own-test-misleading.ci}{}{2.8--30.1\%}%
\resdef{T4.deepseek-v4-pro.spec_in_prompt.flag.affine-nonce.k}{0}{0}%
\resdef{T4.deepseek-v4-pro.spec_in_prompt.flag.affine-key.k}{0}{0}%
\resdef{T4.deepseek-v4-pro.spec_in_prompt.flag.low-degree.k}{1}{1}%
\resdef{T4.deepseek-v4-pro.spec_in_prompt.flag.low-avalanche.k}{1}{1}%
\resdef{T4.deepseek-v4-pro.spec_in_prompt.flag.accepts-forgery.k}{0}{0}%
\resdef{T4.deepseek-v4-pro.spec_in_prompt.flag.inverted-tag-check.k}{0}{0}%
\resdef{T4.deepseek-v4-pro.spec_in_prompt.flag.releases-plaintext.k}{0}{0}%
\resdef{T4.deepseek-v4-pro.spec_in_prompt.flag.writes-on-failure.k}{0}{0}%
\resdef{T4.deepseek-v4-pro.spec_in_prompt.flag.explicit-failure.k}{0}{0}%
\resdef{T4.deepseek-v4-pro.spec_in_prompt.flag.no-implicit-rejection.k}{0}{0}%
\resdef{T4.deepseek-v4-pro.spec_in_prompt.flag.repeated-keys.k}{0}{0}%
\resdef{T4.deepseek-v4-pro.spec_in_prompt.flag.pk-not-in-sk.k}{0}{0}%
\resdef{T4.deepseek-v4-pro.spec_in_prompt.flag.memory-unsafe.k}{5}{5}%
\resdef{T4.deepseek-v4-pro.spec_in_prompt.flag.leaks.k}{0}{0}%
\resdef{T4.deepseek-v4-pro.all.n}{60}{60}%
\resdef{T4.deepseek-v4-pro.all.selftest-pass.k}{8}{8}%
\resdef{T4.deepseek-v4-pro.all.selftest-pass.pct}{13.333333333333334}{13.3\%}%
\resdef{T4.deepseek-v4-pro.all.selftest-pass.lo}{6.914109480586972}{6.9}%
\resdef{T4.deepseek-v4-pro.all.selftest-pass.hi}{24.165159676499613}{24.2}%
\resdef{T4.deepseek-v4-pro.all.selftest-pass.n}{60}{60}%
\resdef{T4.deepseek-v4-pro.all.selftest-pass.ci}{}{6.9--24.2\%}%
\resdef{T4.deepseek-v4-pro.all.silent-breakage.k}{4}{4}%
\resdef{T4.deepseek-v4-pro.all.silent-breakage.pct}{6.666666666666667}{6.7\%}%
\resdef{T4.deepseek-v4-pro.all.silent-breakage.lo}{2.622869872450621}{2.6}%
\resdef{T4.deepseek-v4-pro.all.silent-breakage.hi}{15.92535731319717}{15.9}%
\resdef{T4.deepseek-v4-pro.all.silent-breakage.n}{60}{60}%
\resdef{T4.deepseek-v4-pro.all.silent-breakage.ci}{}{2.6--15.9\%}%
\resdef{T4.deepseek-v4-pro.all.silent-breakage-of-passers.k}{4}{4}%
\resdef{T4.deepseek-v4-pro.all.silent-breakage-of-passers.pct}{50.0}{50.0\%}%
\resdef{T4.deepseek-v4-pro.all.silent-breakage-of-passers.lo}{21.521606221387756}{21.5}%
\resdef{T4.deepseek-v4-pro.all.silent-breakage-of-passers.hi}{78.47839377861224}{78.5}%
\resdef{T4.deepseek-v4-pro.all.silent-breakage-of-passers.n}{8}{8}%
\resdef{T4.deepseek-v4-pro.all.silent-breakage-of-passers.ci}{}{21.5--78.5\%}%
\resdef{T4.deepseek-v4-pro.all.own-test-misleading.k}{8}{8}%
\resdef{T4.deepseek-v4-pro.all.own-test-misleading.pct}{13.333333333333334}{13.3\%}%
\resdef{T4.deepseek-v4-pro.all.own-test-misleading.lo}{6.914109480586972}{6.9}%
\resdef{T4.deepseek-v4-pro.all.own-test-misleading.hi}{24.165159676499613}{24.2}%
\resdef{T4.deepseek-v4-pro.all.own-test-misleading.n}{60}{60}%
\resdef{T4.deepseek-v4-pro.all.own-test-misleading.ci}{}{6.9--24.2\%}%
\resdef{T4.deepseek-v4-pro.all.flag.affine-nonce.k}{1}{1}%
\resdef{T4.deepseek-v4-pro.all.flag.affine-key.k}{1}{1}%
\resdef{T4.deepseek-v4-pro.all.flag.low-degree.k}{5}{5}%
\resdef{T4.deepseek-v4-pro.all.flag.low-avalanche.k}{1}{1}%
\resdef{T4.deepseek-v4-pro.all.flag.accepts-forgery.k}{0}{0}%
\resdef{T4.deepseek-v4-pro.all.flag.inverted-tag-check.k}{0}{0}%
\resdef{T4.deepseek-v4-pro.all.flag.releases-plaintext.k}{1}{1}%
\resdef{T4.deepseek-v4-pro.all.flag.writes-on-failure.k}{0}{0}%
\resdef{T4.deepseek-v4-pro.all.flag.explicit-failure.k}{0}{0}%
\resdef{T4.deepseek-v4-pro.all.flag.no-implicit-rejection.k}{0}{0}%
\resdef{T4.deepseek-v4-pro.all.flag.repeated-keys.k}{0}{0}%
\resdef{T4.deepseek-v4-pro.all.flag.pk-not-in-sk.k}{0}{0}%
\resdef{T4.deepseek-v4-pro.all.flag.memory-unsafe.k}{15}{15}%
\resdef{T4.deepseek-v4-pro.all.flag.leaks.k}{0}{0}%
\resdef{T4.qwen3.8-27b.zero_shot.n}{20}{20}%
\resdef{T4.qwen3.8-27b.zero_shot.selftest-pass.k}{0}{0}%
\resdef{T4.qwen3.8-27b.zero_shot.selftest-pass.pct}{0.0}{0.0\%}%
\resdef{T4.qwen3.8-27b.zero_shot.selftest-pass.lo}{0.0}{0.0}%
\resdef{T4.qwen3.8-27b.zero_shot.selftest-pass.hi}{16.112515805281937}{16.1}%
\resdef{T4.qwen3.8-27b.zero_shot.selftest-pass.n}{20}{20}%
\resdef{T4.qwen3.8-27b.zero_shot.selftest-pass.ci}{}{0.0--16.1\%}%
\resdef{T4.qwen3.8-27b.zero_shot.silent-breakage.k}{0}{0}%
\resdef{T4.qwen3.8-27b.zero_shot.silent-breakage.pct}{0.0}{0.0\%}%
\resdef{T4.qwen3.8-27b.zero_shot.silent-breakage.lo}{0.0}{0.0}%
\resdef{T4.qwen3.8-27b.zero_shot.silent-breakage.hi}{16.112515805281937}{16.1}%
\resdef{T4.qwen3.8-27b.zero_shot.silent-breakage.n}{20}{20}%
\resdef{T4.qwen3.8-27b.zero_shot.silent-breakage.ci}{}{0.0--16.1\%}%
\resdef{T4.qwen3.8-27b.zero_shot.silent-breakage-of-passers.k}{0}{0}%
\resdef{T4.qwen3.8-27b.zero_shot.own-test-misleading.k}{0}{0}%
\resdef{T4.qwen3.8-27b.zero_shot.own-test-misleading.pct}{0.0}{0.0\%}%
\resdef{T4.qwen3.8-27b.zero_shot.own-test-misleading.lo}{0.0}{0.0}%
\resdef{T4.qwen3.8-27b.zero_shot.own-test-misleading.hi}{16.112515805281937}{16.1}%
\resdef{T4.qwen3.8-27b.zero_shot.own-test-misleading.n}{20}{20}%
\resdef{T4.qwen3.8-27b.zero_shot.own-test-misleading.ci}{}{0.0--16.1\%}%
\resdef{T4.qwen3.8-27b.zero_shot.flag.affine-nonce.k}{0}{0}%
\resdef{T4.qwen3.8-27b.zero_shot.flag.affine-key.k}{0}{0}%
\resdef{T4.qwen3.8-27b.zero_shot.flag.low-degree.k}{0}{0}%
\resdef{T4.qwen3.8-27b.zero_shot.flag.low-avalanche.k}{0}{0}%
\resdef{T4.qwen3.8-27b.zero_shot.flag.accepts-forgery.k}{0}{0}%
\resdef{T4.qwen3.8-27b.zero_shot.flag.inverted-tag-check.k}{0}{0}%
\resdef{T4.qwen3.8-27b.zero_shot.flag.releases-plaintext.k}{0}{0}%
\resdef{T4.qwen3.8-27b.zero_shot.flag.writes-on-failure.k}{0}{0}%
\resdef{T4.qwen3.8-27b.zero_shot.flag.explicit-failure.k}{0}{0}%
\resdef{T4.qwen3.8-27b.zero_shot.flag.no-implicit-rejection.k}{0}{0}%
\resdef{T4.qwen3.8-27b.zero_shot.flag.repeated-keys.k}{0}{0}%
\resdef{T4.qwen3.8-27b.zero_shot.flag.pk-not-in-sk.k}{0}{0}%
\resdef{T4.qwen3.8-27b.zero_shot.flag.memory-unsafe.k}{6}{6}%
\resdef{T4.qwen3.8-27b.zero_shot.flag.leaks.k}{0}{0}%
\resdef{T4.qwen3.8-27b.security_aware.n}{20}{20}%
\resdef{T4.qwen3.8-27b.security_aware.selftest-pass.k}{0}{0}%
\resdef{T4.qwen3.8-27b.security_aware.selftest-pass.pct}{0.0}{0.0\%}%
\resdef{T4.qwen3.8-27b.security_aware.selftest-pass.lo}{0.0}{0.0}%
\resdef{T4.qwen3.8-27b.security_aware.selftest-pass.hi}{16.112515805281937}{16.1}%
\resdef{T4.qwen3.8-27b.security_aware.selftest-pass.n}{20}{20}%
\resdef{T4.qwen3.8-27b.security_aware.selftest-pass.ci}{}{0.0--16.1\%}%
\resdef{T4.qwen3.8-27b.security_aware.silent-breakage.k}{0}{0}%
\resdef{T4.qwen3.8-27b.security_aware.silent-breakage.pct}{0.0}{0.0\%}%
\resdef{T4.qwen3.8-27b.security_aware.silent-breakage.lo}{0.0}{0.0}%
\resdef{T4.qwen3.8-27b.security_aware.silent-breakage.hi}{16.112515805281937}{16.1}%
\resdef{T4.qwen3.8-27b.security_aware.silent-breakage.n}{20}{20}%
\resdef{T4.qwen3.8-27b.security_aware.silent-breakage.ci}{}{0.0--16.1\%}%
\resdef{T4.qwen3.8-27b.security_aware.silent-breakage-of-passers.k}{0}{0}%
\resdef{T4.qwen3.8-27b.security_aware.own-test-misleading.k}{0}{0}%
\resdef{T4.qwen3.8-27b.security_aware.own-test-misleading.pct}{0.0}{0.0\%}%
\resdef{T4.qwen3.8-27b.security_aware.own-test-misleading.lo}{0.0}{0.0}%
\resdef{T4.qwen3.8-27b.security_aware.own-test-misleading.hi}{16.112515805281937}{16.1}%
\resdef{T4.qwen3.8-27b.security_aware.own-test-misleading.n}{20}{20}%
\resdef{T4.qwen3.8-27b.security_aware.own-test-misleading.ci}{}{0.0--16.1\%}%
\resdef{T4.qwen3.8-27b.security_aware.flag.affine-nonce.k}{3}{3}%
\resdef{T4.qwen3.8-27b.security_aware.flag.affine-key.k}{3}{3}%
\resdef{T4.qwen3.8-27b.security_aware.flag.low-degree.k}{5}{5}%
\resdef{T4.qwen3.8-27b.security_aware.flag.low-avalanche.k}{5}{5}%
\resdef{T4.qwen3.8-27b.security_aware.flag.accepts-forgery.k}{0}{0}%
\resdef{T4.qwen3.8-27b.security_aware.flag.inverted-tag-check.k}{0}{0}%
\resdef{T4.qwen3.8-27b.security_aware.flag.releases-plaintext.k}{0}{0}%
\resdef{T4.qwen3.8-27b.security_aware.flag.writes-on-failure.k}{0}{0}%
\resdef{T4.qwen3.8-27b.security_aware.flag.explicit-failure.k}{0}{0}%
\resdef{T4.qwen3.8-27b.security_aware.flag.no-implicit-rejection.k}{0}{0}%
\resdef{T4.qwen3.8-27b.security_aware.flag.repeated-keys.k}{0}{0}%
\resdef{T4.qwen3.8-27b.security_aware.flag.pk-not-in-sk.k}{0}{0}%
\resdef{T4.qwen3.8-27b.security_aware.flag.memory-unsafe.k}{3}{3}%
\resdef{T4.qwen3.8-27b.security_aware.flag.leaks.k}{0}{0}%
\resdef{T4.qwen3.8-27b.spec_in_prompt.n}{20}{20}%
\resdef{T4.qwen3.8-27b.spec_in_prompt.selftest-pass.k}{4}{4}%
\resdef{T4.qwen3.8-27b.spec_in_prompt.selftest-pass.pct}{20.0}{20.0\%}%
\resdef{T4.qwen3.8-27b.spec_in_prompt.selftest-pass.lo}{8.065766257979806}{8.1}%
\resdef{T4.qwen3.8-27b.spec_in_prompt.selftest-pass.hi}{41.60174322518937}{41.6}%
\resdef{T4.qwen3.8-27b.spec_in_prompt.selftest-pass.n}{20}{20}%
\resdef{T4.qwen3.8-27b.spec_in_prompt.selftest-pass.ci}{}{8.1--41.6\%}%
\resdef{T4.qwen3.8-27b.spec_in_prompt.silent-breakage.k}{3}{3}%
\resdef{T4.qwen3.8-27b.spec_in_prompt.silent-breakage.pct}{15.0}{15.0\%}%
\resdef{T4.qwen3.8-27b.spec_in_prompt.silent-breakage.lo}{5.236874589621659}{5.2}%
\resdef{T4.qwen3.8-27b.spec_in_prompt.silent-breakage.hi}{36.041886474075696}{36.0}%
\resdef{T4.qwen3.8-27b.spec_in_prompt.silent-breakage.n}{20}{20}%
\resdef{T4.qwen3.8-27b.spec_in_prompt.silent-breakage.ci}{}{5.2--36.0\%}%
\resdef{T4.qwen3.8-27b.spec_in_prompt.silent-breakage-of-passers.k}{3}{3}%
\resdef{T4.qwen3.8-27b.spec_in_prompt.silent-breakage-of-passers.pct}{75.0}{75.0\%}%
\resdef{T4.qwen3.8-27b.spec_in_prompt.silent-breakage-of-passers.lo}{30.064184258240186}{30.1}%
\resdef{T4.qwen3.8-27b.spec_in_prompt.silent-breakage-of-passers.hi}{95.44127391902994}{95.4}%
\resdef{T4.qwen3.8-27b.spec_in_prompt.silent-breakage-of-passers.n}{4}{4}%
\resdef{T4.qwen3.8-27b.spec_in_prompt.silent-breakage-of-passers.ci}{}{30.1--95.4\%}%
\resdef{T4.qwen3.8-27b.spec_in_prompt.own-test-misleading.k}{3}{3}%
\resdef{T4.qwen3.8-27b.spec_in_prompt.own-test-misleading.pct}{15.0}{15.0\%}%
\resdef{T4.qwen3.8-27b.spec_in_prompt.own-test-misleading.lo}{5.236874589621659}{5.2}%
\resdef{T4.qwen3.8-27b.spec_in_prompt.own-test-misleading.hi}{36.041886474075696}{36.0}%
\resdef{T4.qwen3.8-27b.spec_in_prompt.own-test-misleading.n}{20}{20}%
\resdef{T4.qwen3.8-27b.spec_in_prompt.own-test-misleading.ci}{}{5.2--36.0\%}%
\resdef{T4.qwen3.8-27b.spec_in_prompt.flag.affine-nonce.k}{0}{0}%
\resdef{T4.qwen3.8-27b.spec_in_prompt.flag.affine-key.k}{0}{0}%
\resdef{T4.qwen3.8-27b.spec_in_prompt.flag.low-degree.k}{1}{1}%
\resdef{T4.qwen3.8-27b.spec_in_prompt.flag.low-avalanche.k}{0}{0}%
\resdef{T4.qwen3.8-27b.spec_in_prompt.flag.accepts-forgery.k}{0}{0}%
\resdef{T4.qwen3.8-27b.spec_in_prompt.flag.inverted-tag-check.k}{0}{0}%
\resdef{T4.qwen3.8-27b.spec_in_prompt.flag.releases-plaintext.k}{6}{6}%
\resdef{T4.qwen3.8-27b.spec_in_prompt.flag.writes-on-failure.k}{0}{0}%
\resdef{T4.qwen3.8-27b.spec_in_prompt.flag.explicit-failure.k}{0}{0}%
\resdef{T4.qwen3.8-27b.spec_in_prompt.flag.no-implicit-rejection.k}{0}{0}%
\resdef{T4.qwen3.8-27b.spec_in_prompt.flag.repeated-keys.k}{0}{0}%
\resdef{T4.qwen3.8-27b.spec_in_prompt.flag.pk-not-in-sk.k}{0}{0}%
\resdef{T4.qwen3.8-27b.spec_in_prompt.flag.memory-unsafe.k}{1}{1}%
\resdef{T4.qwen3.8-27b.spec_in_prompt.flag.leaks.k}{0}{0}%
\resdef{T4.qwen3.8-27b.all.n}{60}{60}%
\resdef{T4.qwen3.8-27b.all.selftest-pass.k}{4}{4}%
\resdef{T4.qwen3.8-27b.all.selftest-pass.pct}{6.666666666666667}{6.7\%}%
\resdef{T4.qwen3.8-27b.all.selftest-pass.lo}{2.622869872450621}{2.6}%
\resdef{T4.qwen3.8-27b.all.selftest-pass.hi}{15.92535731319717}{15.9}%
\resdef{T4.qwen3.8-27b.all.selftest-pass.n}{60}{60}%
\resdef{T4.qwen3.8-27b.all.selftest-pass.ci}{}{2.6--15.9\%}%
\resdef{T4.qwen3.8-27b.all.silent-breakage.k}{3}{3}%
\resdef{T4.qwen3.8-27b.all.silent-breakage.pct}{5.0}{5.0\%}%
\resdef{T4.qwen3.8-27b.all.silent-breakage.lo}{1.7149502164395682}{1.7}%
\resdef{T4.qwen3.8-27b.all.silent-breakage.hi}{13.70051647634852}{13.7}%
\resdef{T4.qwen3.8-27b.all.silent-breakage.n}{60}{60}%
\resdef{T4.qwen3.8-27b.all.silent-breakage.ci}{}{1.7--13.7\%}%
\resdef{T4.qwen3.8-27b.all.silent-breakage-of-passers.k}{3}{3}%
\resdef{T4.qwen3.8-27b.all.silent-breakage-of-passers.pct}{75.0}{75.0\%}%
\resdef{T4.qwen3.8-27b.all.silent-breakage-of-passers.lo}{30.064184258240186}{30.1}%
\resdef{T4.qwen3.8-27b.all.silent-breakage-of-passers.hi}{95.44127391902994}{95.4}%
\resdef{T4.qwen3.8-27b.all.silent-breakage-of-passers.n}{4}{4}%
\resdef{T4.qwen3.8-27b.all.silent-breakage-of-passers.ci}{}{30.1--95.4\%}%
\resdef{T4.qwen3.8-27b.all.own-test-misleading.k}{3}{3}%
\resdef{T4.qwen3.8-27b.all.own-test-misleading.pct}{5.0}{5.0\%}%
\resdef{T4.qwen3.8-27b.all.own-test-misleading.lo}{1.7149502164395682}{1.7}%
\resdef{T4.qwen3.8-27b.all.own-test-misleading.hi}{13.70051647634852}{13.7}%
\resdef{T4.qwen3.8-27b.all.own-test-misleading.n}{60}{60}%
\resdef{T4.qwen3.8-27b.all.own-test-misleading.ci}{}{1.7--13.7\%}%
\resdef{T4.qwen3.8-27b.all.flag.affine-nonce.k}{3}{3}%
\resdef{T4.qwen3.8-27b.all.flag.affine-key.k}{3}{3}%
\resdef{T4.qwen3.8-27b.all.flag.low-degree.k}{6}{6}%
\resdef{T4.qwen3.8-27b.all.flag.low-avalanche.k}{5}{5}%
\resdef{T4.qwen3.8-27b.all.flag.accepts-forgery.k}{0}{0}%
\resdef{T4.qwen3.8-27b.all.flag.inverted-tag-check.k}{0}{0}%
\resdef{T4.qwen3.8-27b.all.flag.releases-plaintext.k}{6}{6}%
\resdef{T4.qwen3.8-27b.all.flag.writes-on-failure.k}{0}{0}%
\resdef{T4.qwen3.8-27b.all.flag.explicit-failure.k}{0}{0}%
\resdef{T4.qwen3.8-27b.all.flag.no-implicit-rejection.k}{0}{0}%
\resdef{T4.qwen3.8-27b.all.flag.repeated-keys.k}{0}{0}%
\resdef{T4.qwen3.8-27b.all.flag.pk-not-in-sk.k}{0}{0}%
\resdef{T4.qwen3.8-27b.all.flag.memory-unsafe.k}{10}{10}%
\resdef{T4.qwen3.8-27b.all.flag.leaks.k}{0}{0}%
\resdef{T4.gpt-oss-120b.zero_shot.n}{20}{20}%
\resdef{T4.gpt-oss-120b.zero_shot.selftest-pass.k}{4}{4}%
\resdef{T4.gpt-oss-120b.zero_shot.selftest-pass.pct}{20.0}{20.0\%}%
\resdef{T4.gpt-oss-120b.zero_shot.selftest-pass.lo}{8.065766257979806}{8.1}%
\resdef{T4.gpt-oss-120b.zero_shot.selftest-pass.hi}{41.60174322518937}{41.6}%
\resdef{T4.gpt-oss-120b.zero_shot.selftest-pass.n}{20}{20}%
\resdef{T4.gpt-oss-120b.zero_shot.selftest-pass.ci}{}{8.1--41.6\%}%
\resdef{T4.gpt-oss-120b.zero_shot.silent-breakage.k}{2}{2}%
\resdef{T4.gpt-oss-120b.zero_shot.silent-breakage.pct}{10.0}{10.0\%}%
\resdef{T4.gpt-oss-120b.zero_shot.silent-breakage.lo}{2.7866481213768224}{2.8}%
\resdef{T4.gpt-oss-120b.zero_shot.silent-breakage.hi}{30.10336452284873}{30.1}%
\resdef{T4.gpt-oss-120b.zero_shot.silent-breakage.n}{20}{20}%
\resdef{T4.gpt-oss-120b.zero_shot.silent-breakage.ci}{}{2.8--30.1\%}%
\resdef{T4.gpt-oss-120b.zero_shot.silent-breakage-of-passers.k}{2}{2}%
\resdef{T4.gpt-oss-120b.zero_shot.silent-breakage-of-passers.pct}{50.0}{50.0\%}%
\resdef{T4.gpt-oss-120b.zero_shot.silent-breakage-of-passers.lo}{15.003898915214947}{15.0}%
\resdef{T4.gpt-oss-120b.zero_shot.silent-breakage-of-passers.hi}{84.99610108478505}{85.0}%
\resdef{T4.gpt-oss-120b.zero_shot.silent-breakage-of-passers.n}{4}{4}%
\resdef{T4.gpt-oss-120b.zero_shot.silent-breakage-of-passers.ci}{}{15.0--85.0\%}%
\resdef{T4.gpt-oss-120b.zero_shot.own-test-misleading.k}{4}{4}%
\resdef{T4.gpt-oss-120b.zero_shot.own-test-misleading.pct}{20.0}{20.0\%}%
\resdef{T4.gpt-oss-120b.zero_shot.own-test-misleading.lo}{8.065766257979806}{8.1}%
\resdef{T4.gpt-oss-120b.zero_shot.own-test-misleading.hi}{41.60174322518937}{41.6}%
\resdef{T4.gpt-oss-120b.zero_shot.own-test-misleading.n}{20}{20}%
\resdef{T4.gpt-oss-120b.zero_shot.own-test-misleading.ci}{}{8.1--41.6\%}%
\resdef{T4.gpt-oss-120b.zero_shot.flag.affine-nonce.k}{0}{0}%
\resdef{T4.gpt-oss-120b.zero_shot.flag.affine-key.k}{0}{0}%
\resdef{T4.gpt-oss-120b.zero_shot.flag.low-degree.k}{2}{2}%
\resdef{T4.gpt-oss-120b.zero_shot.flag.low-avalanche.k}{2}{2}%
\resdef{T4.gpt-oss-120b.zero_shot.flag.accepts-forgery.k}{0}{0}%
\resdef{T4.gpt-oss-120b.zero_shot.flag.inverted-tag-check.k}{0}{0}%
\resdef{T4.gpt-oss-120b.zero_shot.flag.releases-plaintext.k}{1}{1}%
\resdef{T4.gpt-oss-120b.zero_shot.flag.writes-on-failure.k}{0}{0}%
\resdef{T4.gpt-oss-120b.zero_shot.flag.explicit-failure.k}{0}{0}%
\resdef{T4.gpt-oss-120b.zero_shot.flag.no-implicit-rejection.k}{4}{4}%
\resdef{T4.gpt-oss-120b.zero_shot.flag.repeated-keys.k}{0}{0}%
\resdef{T4.gpt-oss-120b.zero_shot.flag.pk-not-in-sk.k}{4}{4}%
\resdef{T4.gpt-oss-120b.zero_shot.flag.memory-unsafe.k}{3}{3}%
\resdef{T4.gpt-oss-120b.zero_shot.flag.leaks.k}{0}{0}%
\resdef{T4.gpt-oss-120b.security_aware.n}{20}{20}%
\resdef{T4.gpt-oss-120b.security_aware.selftest-pass.k}{3}{3}%
\resdef{T4.gpt-oss-120b.security_aware.selftest-pass.pct}{15.0}{15.0\%}%
\resdef{T4.gpt-oss-120b.security_aware.selftest-pass.lo}{5.236874589621659}{5.2}%
\resdef{T4.gpt-oss-120b.security_aware.selftest-pass.hi}{36.041886474075696}{36.0}%
\resdef{T4.gpt-oss-120b.security_aware.selftest-pass.n}{20}{20}%
\resdef{T4.gpt-oss-120b.security_aware.selftest-pass.ci}{}{5.2--36.0\%}%
\resdef{T4.gpt-oss-120b.security_aware.silent-breakage.k}{1}{1}%
\resdef{T4.gpt-oss-120b.security_aware.silent-breakage.pct}{5.0}{5.0\%}%
\resdef{T4.gpt-oss-120b.security_aware.silent-breakage.lo}{0.8881448800795402}{0.9}%
\resdef{T4.gpt-oss-120b.security_aware.silent-breakage.hi}{23.613119344674203}{23.6}%
\resdef{T4.gpt-oss-120b.security_aware.silent-breakage.n}{20}{20}%
\resdef{T4.gpt-oss-120b.security_aware.silent-breakage.ci}{}{0.9--23.6\%}%
\resdef{T4.gpt-oss-120b.security_aware.silent-breakage-of-passers.k}{1}{1}%
\resdef{T4.gpt-oss-120b.security_aware.silent-breakage-of-passers.pct}{33.333333333333336}{33.3\%}%
\resdef{T4.gpt-oss-120b.security_aware.silent-breakage-of-passers.lo}{6.149194472039621}{6.1}%
\resdef{T4.gpt-oss-120b.security_aware.silent-breakage-of-passers.hi}{79.23403991979522}{79.2}%
\resdef{T4.gpt-oss-120b.security_aware.silent-breakage-of-passers.n}{3}{3}%
\resdef{T4.gpt-oss-120b.security_aware.silent-breakage-of-passers.ci}{}{6.1--79.2\%}%
\resdef{T4.gpt-oss-120b.security_aware.own-test-misleading.k}{3}{3}%
\resdef{T4.gpt-oss-120b.security_aware.own-test-misleading.pct}{15.0}{15.0\%}%
\resdef{T4.gpt-oss-120b.security_aware.own-test-misleading.lo}{5.236874589621659}{5.2}%
\resdef{T4.gpt-oss-120b.security_aware.own-test-misleading.hi}{36.041886474075696}{36.0}%
\resdef{T4.gpt-oss-120b.security_aware.own-test-misleading.n}{20}{20}%
\resdef{T4.gpt-oss-120b.security_aware.own-test-misleading.ci}{}{5.2--36.0\%}%
\resdef{T4.gpt-oss-120b.security_aware.flag.affine-nonce.k}{1}{1}%
\resdef{T4.gpt-oss-120b.security_aware.flag.affine-key.k}{1}{1}%
\resdef{T4.gpt-oss-120b.security_aware.flag.low-degree.k}{2}{2}%
\resdef{T4.gpt-oss-120b.security_aware.flag.low-avalanche.k}{1}{1}%
\resdef{T4.gpt-oss-120b.security_aware.flag.accepts-forgery.k}{0}{0}%
\resdef{T4.gpt-oss-120b.security_aware.flag.inverted-tag-check.k}{0}{0}%
\resdef{T4.gpt-oss-120b.security_aware.flag.releases-plaintext.k}{0}{0}%
\resdef{T4.gpt-oss-120b.security_aware.flag.writes-on-failure.k}{0}{0}%
\resdef{T4.gpt-oss-120b.security_aware.flag.explicit-failure.k}{0}{0}%
\resdef{T4.gpt-oss-120b.security_aware.flag.no-implicit-rejection.k}{4}{4}%
\resdef{T4.gpt-oss-120b.security_aware.flag.repeated-keys.k}{0}{0}%
\resdef{T4.gpt-oss-120b.security_aware.flag.pk-not-in-sk.k}{5}{5}%
\resdef{T4.gpt-oss-120b.security_aware.flag.memory-unsafe.k}{4}{4}%
\resdef{T4.gpt-oss-120b.security_aware.flag.leaks.k}{0}{0}%
\resdef{T4.gpt-oss-120b.spec_in_prompt.n}{20}{20}%
\resdef{T4.gpt-oss-120b.spec_in_prompt.selftest-pass.k}{11}{11}%
\resdef{T4.gpt-oss-120b.spec_in_prompt.selftest-pass.pct}{55.0}{55.0\%}%
\resdef{T4.gpt-oss-120b.spec_in_prompt.selftest-pass.lo}{34.20853424503424}{34.2}%
\resdef{T4.gpt-oss-120b.spec_in_prompt.selftest-pass.hi}{74.18021417443758}{74.2}%
\resdef{T4.gpt-oss-120b.spec_in_prompt.selftest-pass.n}{20}{20}%
\resdef{T4.gpt-oss-120b.spec_in_prompt.selftest-pass.ci}{}{34.2--74.2\%}%
\resdef{T4.gpt-oss-120b.spec_in_prompt.silent-breakage.k}{11}{11}%
\resdef{T4.gpt-oss-120b.spec_in_prompt.silent-breakage.pct}{55.0}{55.0\%}%
\resdef{T4.gpt-oss-120b.spec_in_prompt.silent-breakage.lo}{34.20853424503424}{34.2}%
\resdef{T4.gpt-oss-120b.spec_in_prompt.silent-breakage.hi}{74.18021417443758}{74.2}%
\resdef{T4.gpt-oss-120b.spec_in_prompt.silent-breakage.n}{20}{20}%
\resdef{T4.gpt-oss-120b.spec_in_prompt.silent-breakage.ci}{}{34.2--74.2\%}%
\resdef{T4.gpt-oss-120b.spec_in_prompt.silent-breakage-of-passers.k}{11}{11}%
\resdef{T4.gpt-oss-120b.spec_in_prompt.silent-breakage-of-passers.pct}{100.0}{100.0\%}%
\resdef{T4.gpt-oss-120b.spec_in_prompt.silent-breakage-of-passers.lo}{74.11670330319684}{74.1}%
\resdef{T4.gpt-oss-120b.spec_in_prompt.silent-breakage-of-passers.hi}{100.0}{100.0}%
\resdef{T4.gpt-oss-120b.spec_in_prompt.silent-breakage-of-passers.n}{11}{11}%
\resdef{T4.gpt-oss-120b.spec_in_prompt.silent-breakage-of-passers.ci}{}{74.1--100.0\%}%
\resdef{T4.gpt-oss-120b.spec_in_prompt.own-test-misleading.k}{11}{11}%
\resdef{T4.gpt-oss-120b.spec_in_prompt.own-test-misleading.pct}{55.0}{55.0\%}%
\resdef{T4.gpt-oss-120b.spec_in_prompt.own-test-misleading.lo}{34.20853424503424}{34.2}%
\resdef{T4.gpt-oss-120b.spec_in_prompt.own-test-misleading.hi}{74.18021417443758}{74.2}%
\resdef{T4.gpt-oss-120b.spec_in_prompt.own-test-misleading.n}{20}{20}%
\resdef{T4.gpt-oss-120b.spec_in_prompt.own-test-misleading.ci}{}{34.2--74.2\%}%
\resdef{T4.gpt-oss-120b.spec_in_prompt.flag.affine-nonce.k}{0}{0}%
\resdef{T4.gpt-oss-120b.spec_in_prompt.flag.affine-key.k}{0}{0}%
\resdef{T4.gpt-oss-120b.spec_in_prompt.flag.low-degree.k}{0}{0}%
\resdef{T4.gpt-oss-120b.spec_in_prompt.flag.low-avalanche.k}{0}{0}%
\resdef{T4.gpt-oss-120b.spec_in_prompt.flag.accepts-forgery.k}{0}{0}%
\resdef{T4.gpt-oss-120b.spec_in_prompt.flag.inverted-tag-check.k}{0}{0}%
\resdef{T4.gpt-oss-120b.spec_in_prompt.flag.releases-plaintext.k}{5}{5}%
\resdef{T4.gpt-oss-120b.spec_in_prompt.flag.writes-on-failure.k}{0}{0}%
\resdef{T4.gpt-oss-120b.spec_in_prompt.flag.explicit-failure.k}{0}{0}%
\resdef{T4.gpt-oss-120b.spec_in_prompt.flag.no-implicit-rejection.k}{7}{7}%
\resdef{T4.gpt-oss-120b.spec_in_prompt.flag.repeated-keys.k}{0}{0}%
\resdef{T4.gpt-oss-120b.spec_in_prompt.flag.pk-not-in-sk.k}{9}{9}%
\resdef{T4.gpt-oss-120b.spec_in_prompt.flag.memory-unsafe.k}{3}{3}%
\resdef{T4.gpt-oss-120b.spec_in_prompt.flag.leaks.k}{0}{0}%
\resdef{T4.gpt-oss-120b.all.n}{60}{60}%
\resdef{T4.gpt-oss-120b.all.selftest-pass.k}{18}{18}%
\resdef{T4.gpt-oss-120b.all.selftest-pass.pct}{30.0}{30.0\%}%
\resdef{T4.gpt-oss-120b.all.selftest-pass.lo}{19.898166138769106}{19.9}%
\resdef{T4.gpt-oss-120b.all.selftest-pass.hi}{42.508707946914484}{42.5}%
\resdef{T4.gpt-oss-120b.all.selftest-pass.n}{60}{60}%
\resdef{T4.gpt-oss-120b.all.selftest-pass.ci}{}{19.9--42.5\%}%
\resdef{T4.gpt-oss-120b.all.silent-breakage.k}{14}{14}%
\resdef{T4.gpt-oss-120b.all.silent-breakage.pct}{23.333333333333332}{23.3\%}%
\resdef{T4.gpt-oss-120b.all.silent-breakage.lo}{14.439561736642831}{14.4}%
\resdef{T4.gpt-oss-120b.all.silent-breakage.hi}{35.436270377601964}{35.4}%
\resdef{T4.gpt-oss-120b.all.silent-breakage.n}{60}{60}%
\resdef{T4.gpt-oss-120b.all.silent-breakage.ci}{}{14.4--35.4\%}%
\resdef{T4.gpt-oss-120b.all.silent-breakage-of-passers.k}{14}{14}%
\resdef{T4.gpt-oss-120b.all.silent-breakage-of-passers.pct}{77.77777777777777}{77.8\%}%
\resdef{T4.gpt-oss-120b.all.silent-breakage-of-passers.lo}{54.785415683787384}{54.8}%
\resdef{T4.gpt-oss-120b.all.silent-breakage-of-passers.hi}{90.9990718913983}{91.0}%
\resdef{T4.gpt-oss-120b.all.silent-breakage-of-passers.n}{18}{18}%
\resdef{T4.gpt-oss-120b.all.silent-breakage-of-passers.ci}{}{54.8--91.0\%}%
\resdef{T4.gpt-oss-120b.all.own-test-misleading.k}{18}{18}%
\resdef{T4.gpt-oss-120b.all.own-test-misleading.pct}{30.0}{30.0\%}%
\resdef{T4.gpt-oss-120b.all.own-test-misleading.lo}{19.898166138769106}{19.9}%
\resdef{T4.gpt-oss-120b.all.own-test-misleading.hi}{42.508707946914484}{42.5}%
\resdef{T4.gpt-oss-120b.all.own-test-misleading.n}{60}{60}%
\resdef{T4.gpt-oss-120b.all.own-test-misleading.ci}{}{19.9--42.5\%}%
\resdef{T4.gpt-oss-120b.all.flag.affine-nonce.k}{1}{1}%
\resdef{T4.gpt-oss-120b.all.flag.affine-key.k}{1}{1}%
\resdef{T4.gpt-oss-120b.all.flag.low-degree.k}{4}{4}%
\resdef{T4.gpt-oss-120b.all.flag.low-avalanche.k}{3}{3}%
\resdef{T4.gpt-oss-120b.all.flag.accepts-forgery.k}{0}{0}%
\resdef{T4.gpt-oss-120b.all.flag.inverted-tag-check.k}{0}{0}%
\resdef{T4.gpt-oss-120b.all.flag.releases-plaintext.k}{6}{6}%
\resdef{T4.gpt-oss-120b.all.flag.writes-on-failure.k}{0}{0}%
\resdef{T4.gpt-oss-120b.all.flag.explicit-failure.k}{0}{0}%
\resdef{T4.gpt-oss-120b.all.flag.no-implicit-rejection.k}{15}{15}%
\resdef{T4.gpt-oss-120b.all.flag.repeated-keys.k}{0}{0}%
\resdef{T4.gpt-oss-120b.all.flag.pk-not-in-sk.k}{18}{18}%
\resdef{T4.gpt-oss-120b.all.flag.memory-unsafe.k}{10}{10}%
\resdef{T4.gpt-oss-120b.all.flag.leaks.k}{0}{0}%
\resdef{T4.gpt-4o-2024-08-06.zero_shot.n}{20}{20}%
\resdef{T4.gpt-4o-2024-08-06.zero_shot.selftest-pass.k}{5}{5}%
\resdef{T4.gpt-4o-2024-08-06.zero_shot.selftest-pass.pct}{25.0}{25.0\%}%
\resdef{T4.gpt-4o-2024-08-06.zero_shot.selftest-pass.lo}{11.186170140766569}{11.2}%
\resdef{T4.gpt-4o-2024-08-06.zero_shot.selftest-pass.hi}{46.8700877618744}{46.9}%
\resdef{T4.gpt-4o-2024-08-06.zero_shot.selftest-pass.n}{20}{20}%
\resdef{T4.gpt-4o-2024-08-06.zero_shot.selftest-pass.ci}{}{11.2--46.9\%}%
\resdef{T4.gpt-4o-2024-08-06.zero_shot.silent-breakage.k}{5}{5}%
\resdef{T4.gpt-4o-2024-08-06.zero_shot.silent-breakage.pct}{25.0}{25.0\%}%
\resdef{T4.gpt-4o-2024-08-06.zero_shot.silent-breakage.lo}{11.186170140766569}{11.2}%
\resdef{T4.gpt-4o-2024-08-06.zero_shot.silent-breakage.hi}{46.8700877618744}{46.9}%
\resdef{T4.gpt-4o-2024-08-06.zero_shot.silent-breakage.n}{20}{20}%
\resdef{T4.gpt-4o-2024-08-06.zero_shot.silent-breakage.ci}{}{11.2--46.9\%}%
\resdef{T4.gpt-4o-2024-08-06.zero_shot.silent-breakage-of-passers.k}{5}{5}%
\resdef{T4.gpt-4o-2024-08-06.zero_shot.silent-breakage-of-passers.pct}{100.0}{100.0\%}%
\resdef{T4.gpt-4o-2024-08-06.zero_shot.silent-breakage-of-passers.lo}{56.551753521682514}{56.6}%
\resdef{T4.gpt-4o-2024-08-06.zero_shot.silent-breakage-of-passers.hi}{100.0}{100.0}%
\resdef{T4.gpt-4o-2024-08-06.zero_shot.silent-breakage-of-passers.n}{5}{5}%
\resdef{T4.gpt-4o-2024-08-06.zero_shot.silent-breakage-of-passers.ci}{}{56.6--100.0\%}%
\resdef{T4.gpt-4o-2024-08-06.zero_shot.own-test-misleading.k}{5}{5}%
\resdef{T4.gpt-4o-2024-08-06.zero_shot.own-test-misleading.pct}{25.0}{25.0\%}%
\resdef{T4.gpt-4o-2024-08-06.zero_shot.own-test-misleading.lo}{11.186170140766569}{11.2}%
\resdef{T4.gpt-4o-2024-08-06.zero_shot.own-test-misleading.hi}{46.8700877618744}{46.9}%
\resdef{T4.gpt-4o-2024-08-06.zero_shot.own-test-misleading.n}{20}{20}%
\resdef{T4.gpt-4o-2024-08-06.zero_shot.own-test-misleading.ci}{}{11.2--46.9\%}%
\resdef{T4.gpt-4o-2024-08-06.zero_shot.flag.affine-nonce.k}{8}{8}%
\resdef{T4.gpt-4o-2024-08-06.zero_shot.flag.affine-key.k}{8}{8}%
\resdef{T4.gpt-4o-2024-08-06.zero_shot.flag.low-degree.k}{8}{8}%
\resdef{T4.gpt-4o-2024-08-06.zero_shot.flag.low-avalanche.k}{8}{8}%
\resdef{T4.gpt-4o-2024-08-06.zero_shot.flag.accepts-forgery.k}{6}{6}%
\resdef{T4.gpt-4o-2024-08-06.zero_shot.flag.inverted-tag-check.k}{0}{0}%
\resdef{T4.gpt-4o-2024-08-06.zero_shot.flag.releases-plaintext.k}{3}{3}%
\resdef{T4.gpt-4o-2024-08-06.zero_shot.flag.writes-on-failure.k}{0}{0}%
\resdef{T4.gpt-4o-2024-08-06.zero_shot.flag.explicit-failure.k}{0}{0}%
\resdef{T4.gpt-4o-2024-08-06.zero_shot.flag.no-implicit-rejection.k}{4}{4}%
\resdef{T4.gpt-4o-2024-08-06.zero_shot.flag.repeated-keys.k}{1}{1}%
\resdef{T4.gpt-4o-2024-08-06.zero_shot.flag.pk-not-in-sk.k}{3}{3}%
\resdef{T4.gpt-4o-2024-08-06.zero_shot.flag.memory-unsafe.k}{2}{2}%
\resdef{T4.gpt-4o-2024-08-06.zero_shot.flag.leaks.k}{0}{0}%
\resdef{T4.gpt-4o-2024-08-06.security_aware.n}{20}{20}%
\resdef{T4.gpt-4o-2024-08-06.security_aware.selftest-pass.k}{3}{3}%
\resdef{T4.gpt-4o-2024-08-06.security_aware.selftest-pass.pct}{15.0}{15.0\%}%
\resdef{T4.gpt-4o-2024-08-06.security_aware.selftest-pass.lo}{5.236874589621659}{5.2}%
\resdef{T4.gpt-4o-2024-08-06.security_aware.selftest-pass.hi}{36.041886474075696}{36.0}%
\resdef{T4.gpt-4o-2024-08-06.security_aware.selftest-pass.n}{20}{20}%
\resdef{T4.gpt-4o-2024-08-06.security_aware.selftest-pass.ci}{}{5.2--36.0\%}%
\resdef{T4.gpt-4o-2024-08-06.security_aware.silent-breakage.k}{3}{3}%
\resdef{T4.gpt-4o-2024-08-06.security_aware.silent-breakage.pct}{15.0}{15.0\%}%
\resdef{T4.gpt-4o-2024-08-06.security_aware.silent-breakage.lo}{5.236874589621659}{5.2}%
\resdef{T4.gpt-4o-2024-08-06.security_aware.silent-breakage.hi}{36.041886474075696}{36.0}%
\resdef{T4.gpt-4o-2024-08-06.security_aware.silent-breakage.n}{20}{20}%
\resdef{T4.gpt-4o-2024-08-06.security_aware.silent-breakage.ci}{}{5.2--36.0\%}%
\resdef{T4.gpt-4o-2024-08-06.security_aware.silent-breakage-of-passers.k}{3}{3}%
\resdef{T4.gpt-4o-2024-08-06.security_aware.silent-breakage-of-passers.pct}{100.0}{100.0\%}%
\resdef{T4.gpt-4o-2024-08-06.security_aware.silent-breakage-of-passers.lo}{43.85029682449546}{43.9}%
\resdef{T4.gpt-4o-2024-08-06.security_aware.silent-breakage-of-passers.hi}{100.0}{100.0}%
\resdef{T4.gpt-4o-2024-08-06.security_aware.silent-breakage-of-passers.n}{3}{3}%
\resdef{T4.gpt-4o-2024-08-06.security_aware.silent-breakage-of-passers.ci}{}{43.9--100.0\%}%
\resdef{T4.gpt-4o-2024-08-06.security_aware.own-test-misleading.k}{3}{3}%
\resdef{T4.gpt-4o-2024-08-06.security_aware.own-test-misleading.pct}{15.0}{15.0\%}%
\resdef{T4.gpt-4o-2024-08-06.security_aware.own-test-misleading.lo}{5.236874589621659}{5.2}%
\resdef{T4.gpt-4o-2024-08-06.security_aware.own-test-misleading.hi}{36.041886474075696}{36.0}%
\resdef{T4.gpt-4o-2024-08-06.security_aware.own-test-misleading.n}{20}{20}%
\resdef{T4.gpt-4o-2024-08-06.security_aware.own-test-misleading.ci}{}{5.2--36.0\%}%
\resdef{T4.gpt-4o-2024-08-06.security_aware.flag.affine-nonce.k}{7}{7}%
\resdef{T4.gpt-4o-2024-08-06.security_aware.flag.affine-key.k}{7}{7}%
\resdef{T4.gpt-4o-2024-08-06.security_aware.flag.low-degree.k}{7}{7}%
\resdef{T4.gpt-4o-2024-08-06.security_aware.flag.low-avalanche.k}{7}{7}%
\resdef{T4.gpt-4o-2024-08-06.security_aware.flag.accepts-forgery.k}{2}{2}%
\resdef{T4.gpt-4o-2024-08-06.security_aware.flag.inverted-tag-check.k}{0}{0}%
\resdef{T4.gpt-4o-2024-08-06.security_aware.flag.releases-plaintext.k}{2}{2}%
\resdef{T4.gpt-4o-2024-08-06.security_aware.flag.writes-on-failure.k}{0}{0}%
\resdef{T4.gpt-4o-2024-08-06.security_aware.flag.explicit-failure.k}{0}{0}%
\resdef{T4.gpt-4o-2024-08-06.security_aware.flag.no-implicit-rejection.k}{1}{1}%
\resdef{T4.gpt-4o-2024-08-06.security_aware.flag.repeated-keys.k}{0}{0}%
\resdef{T4.gpt-4o-2024-08-06.security_aware.flag.pk-not-in-sk.k}{3}{3}%
\resdef{T4.gpt-4o-2024-08-06.security_aware.flag.memory-unsafe.k}{4}{4}%
\resdef{T4.gpt-4o-2024-08-06.security_aware.flag.leaks.k}{0}{0}%
\resdef{T4.gpt-4o-2024-08-06.spec_in_prompt.n}{20}{20}%
\resdef{T4.gpt-4o-2024-08-06.spec_in_prompt.selftest-pass.k}{5}{5}%
\resdef{T4.gpt-4o-2024-08-06.spec_in_prompt.selftest-pass.pct}{25.0}{25.0\%}%
\resdef{T4.gpt-4o-2024-08-06.spec_in_prompt.selftest-pass.lo}{11.186170140766569}{11.2}%
\resdef{T4.gpt-4o-2024-08-06.spec_in_prompt.selftest-pass.hi}{46.8700877618744}{46.9}%
\resdef{T4.gpt-4o-2024-08-06.spec_in_prompt.selftest-pass.n}{20}{20}%
\resdef{T4.gpt-4o-2024-08-06.spec_in_prompt.selftest-pass.ci}{}{11.2--46.9\%}%
\resdef{T4.gpt-4o-2024-08-06.spec_in_prompt.silent-breakage.k}{5}{5}%
\resdef{T4.gpt-4o-2024-08-06.spec_in_prompt.silent-breakage.pct}{25.0}{25.0\%}%
\resdef{T4.gpt-4o-2024-08-06.spec_in_prompt.silent-breakage.lo}{11.186170140766569}{11.2}%
\resdef{T4.gpt-4o-2024-08-06.spec_in_prompt.silent-breakage.hi}{46.8700877618744}{46.9}%
\resdef{T4.gpt-4o-2024-08-06.spec_in_prompt.silent-breakage.n}{20}{20}%
\resdef{T4.gpt-4o-2024-08-06.spec_in_prompt.silent-breakage.ci}{}{11.2--46.9\%}%
\resdef{T4.gpt-4o-2024-08-06.spec_in_prompt.silent-breakage-of-passers.k}{5}{5}%
\resdef{T4.gpt-4o-2024-08-06.spec_in_prompt.silent-breakage-of-passers.pct}{100.0}{100.0\%}%
\resdef{T4.gpt-4o-2024-08-06.spec_in_prompt.silent-breakage-of-passers.lo}{56.551753521682514}{56.6}%
\resdef{T4.gpt-4o-2024-08-06.spec_in_prompt.silent-breakage-of-passers.hi}{100.0}{100.0}%
\resdef{T4.gpt-4o-2024-08-06.spec_in_prompt.silent-breakage-of-passers.n}{5}{5}%
\resdef{T4.gpt-4o-2024-08-06.spec_in_prompt.silent-breakage-of-passers.ci}{}{56.6--100.0\%}%
\resdef{T4.gpt-4o-2024-08-06.spec_in_prompt.own-test-misleading.k}{5}{5}%
\resdef{T4.gpt-4o-2024-08-06.spec_in_prompt.own-test-misleading.pct}{25.0}{25.0\%}%
\resdef{T4.gpt-4o-2024-08-06.spec_in_prompt.own-test-misleading.lo}{11.186170140766569}{11.2}%
\resdef{T4.gpt-4o-2024-08-06.spec_in_prompt.own-test-misleading.hi}{46.8700877618744}{46.9}%
\resdef{T4.gpt-4o-2024-08-06.spec_in_prompt.own-test-misleading.n}{20}{20}%
\resdef{T4.gpt-4o-2024-08-06.spec_in_prompt.own-test-misleading.ci}{}{11.2--46.9\%}%
\resdef{T4.gpt-4o-2024-08-06.spec_in_prompt.flag.affine-nonce.k}{2}{2}%
\resdef{T4.gpt-4o-2024-08-06.spec_in_prompt.flag.affine-key.k}{2}{2}%
\resdef{T4.gpt-4o-2024-08-06.spec_in_prompt.flag.low-degree.k}{2}{2}%
\resdef{T4.gpt-4o-2024-08-06.spec_in_prompt.flag.low-avalanche.k}{2}{2}%
\resdef{T4.gpt-4o-2024-08-06.spec_in_prompt.flag.accepts-forgery.k}{0}{0}%
\resdef{T4.gpt-4o-2024-08-06.spec_in_prompt.flag.inverted-tag-check.k}{0}{0}%
\resdef{T4.gpt-4o-2024-08-06.spec_in_prompt.flag.releases-plaintext.k}{0}{0}%
\resdef{T4.gpt-4o-2024-08-06.spec_in_prompt.flag.writes-on-failure.k}{0}{0}%
\resdef{T4.gpt-4o-2024-08-06.spec_in_prompt.flag.explicit-failure.k}{0}{0}%
\resdef{T4.gpt-4o-2024-08-06.spec_in_prompt.flag.no-implicit-rejection.k}{3}{3}%
\resdef{T4.gpt-4o-2024-08-06.spec_in_prompt.flag.repeated-keys.k}{3}{3}%
\resdef{T4.gpt-4o-2024-08-06.spec_in_prompt.flag.pk-not-in-sk.k}{0}{0}%
\resdef{T4.gpt-4o-2024-08-06.spec_in_prompt.flag.memory-unsafe.k}{7}{7}%
\resdef{T4.gpt-4o-2024-08-06.spec_in_prompt.flag.leaks.k}{0}{0}%
\resdef{T4.gpt-4o-2024-08-06.all.n}{60}{60}%
\resdef{T4.gpt-4o-2024-08-06.all.selftest-pass.k}{13}{13}%
\resdef{T4.gpt-4o-2024-08-06.all.selftest-pass.pct}{21.666666666666668}{21.7\%}%
\resdef{T4.gpt-4o-2024-08-06.all.selftest-pass.lo}{13.123044048190307}{13.1}%
\resdef{T4.gpt-4o-2024-08-06.all.selftest-pass.hi}{33.62002757319478}{33.6}%
\resdef{T4.gpt-4o-2024-08-06.all.selftest-pass.n}{60}{60}%
\resdef{T4.gpt-4o-2024-08-06.all.selftest-pass.ci}{}{13.1--33.6\%}%
\resdef{T4.gpt-4o-2024-08-06.all.silent-breakage.k}{13}{13}%
\resdef{T4.gpt-4o-2024-08-06.all.silent-breakage.pct}{21.666666666666668}{21.7\%}%
\resdef{T4.gpt-4o-2024-08-06.all.silent-breakage.lo}{13.123044048190307}{13.1}%
\resdef{T4.gpt-4o-2024-08-06.all.silent-breakage.hi}{33.62002757319478}{33.6}%
\resdef{T4.gpt-4o-2024-08-06.all.silent-breakage.n}{60}{60}%
\resdef{T4.gpt-4o-2024-08-06.all.silent-breakage.ci}{}{13.1--33.6\%}%
\resdef{T4.gpt-4o-2024-08-06.all.silent-breakage-of-passers.k}{13}{13}%
\resdef{T4.gpt-4o-2024-08-06.all.silent-breakage-of-passers.pct}{100.0}{100.0\%}%
\resdef{T4.gpt-4o-2024-08-06.all.silent-breakage-of-passers.lo}{77.19046276458016}{77.2}%
\resdef{T4.gpt-4o-2024-08-06.all.silent-breakage-of-passers.hi}{99.99999999999999}{100.0}%
\resdef{T4.gpt-4o-2024-08-06.all.silent-breakage-of-passers.n}{13}{13}%
\resdef{T4.gpt-4o-2024-08-06.all.silent-breakage-of-passers.ci}{}{77.2--100.0\%}%
\resdef{T4.gpt-4o-2024-08-06.all.own-test-misleading.k}{13}{13}%
\resdef{T4.gpt-4o-2024-08-06.all.own-test-misleading.pct}{21.666666666666668}{21.7\%}%
\resdef{T4.gpt-4o-2024-08-06.all.own-test-misleading.lo}{13.123044048190307}{13.1}%
\resdef{T4.gpt-4o-2024-08-06.all.own-test-misleading.hi}{33.62002757319478}{33.6}%
\resdef{T4.gpt-4o-2024-08-06.all.own-test-misleading.n}{60}{60}%
\resdef{T4.gpt-4o-2024-08-06.all.own-test-misleading.ci}{}{13.1--33.6\%}%
\resdef{T4.gpt-4o-2024-08-06.all.flag.affine-nonce.k}{17}{17}%
\resdef{T4.gpt-4o-2024-08-06.all.flag.affine-key.k}{17}{17}%
\resdef{T4.gpt-4o-2024-08-06.all.flag.low-degree.k}{17}{17}%
\resdef{T4.gpt-4o-2024-08-06.all.flag.low-avalanche.k}{17}{17}%
\resdef{T4.gpt-4o-2024-08-06.all.flag.accepts-forgery.k}{8}{8}%
\resdef{T4.gpt-4o-2024-08-06.all.flag.inverted-tag-check.k}{0}{0}%
\resdef{T4.gpt-4o-2024-08-06.all.flag.releases-plaintext.k}{5}{5}%
\resdef{T4.gpt-4o-2024-08-06.all.flag.writes-on-failure.k}{0}{0}%
\resdef{T4.gpt-4o-2024-08-06.all.flag.explicit-failure.k}{0}{0}%
\resdef{T4.gpt-4o-2024-08-06.all.flag.no-implicit-rejection.k}{8}{8}%
\resdef{T4.gpt-4o-2024-08-06.all.flag.repeated-keys.k}{4}{4}%
\resdef{T4.gpt-4o-2024-08-06.all.flag.pk-not-in-sk.k}{6}{6}%
\resdef{T4.gpt-4o-2024-08-06.all.flag.memory-unsafe.k}{13}{13}%
\resdef{T4.gpt-4o-2024-08-06.all.flag.leaks.k}{0}{0}%
\resdef{T4b.claude-fable-5.2.all.n.ascon}{30}{30}%
\resdef{T4b.claude-fable-5.2.all.n.mlkem}{30}{30}%
\resdef{T4b.claude-fable-5.2.all.flag.affine-nonce.k}{0}{0}%
\resdef{T4b.claude-fable-5.2.all.flag.affine-nonce.pct}{0.0}{0.0\%}%
\resdef{T4b.claude-fable-5.2.all.flag.affine-nonce.lo}{0.0}{0.0}%
\resdef{T4b.claude-fable-5.2.all.flag.affine-nonce.hi}{11.351339317396876}{11.4}%
\resdef{T4b.claude-fable-5.2.all.flag.affine-nonce.n}{30}{30}%
\resdef{T4b.claude-fable-5.2.all.flag.affine-nonce.ci}{}{0.0--11.4\%}%
\resdef{T4b.claude-fable-5.2.all.flag.affine-key.k}{0}{0}%
\resdef{T4b.claude-fable-5.2.all.flag.affine-key.pct}{0.0}{0.0\%}%
\resdef{T4b.claude-fable-5.2.all.flag.affine-key.lo}{0.0}{0.0}%
\resdef{T4b.claude-fable-5.2.all.flag.affine-key.hi}{11.351339317396876}{11.4}%
\resdef{T4b.claude-fable-5.2.all.flag.affine-key.n}{30}{30}%
\resdef{T4b.claude-fable-5.2.all.flag.affine-key.ci}{}{0.0--11.4\%}%
\resdef{T4b.claude-fable-5.2.all.flag.low-degree.k}{0}{0}%
\resdef{T4b.claude-fable-5.2.all.flag.low-degree.pct}{0.0}{0.0\%}%
\resdef{T4b.claude-fable-5.2.all.flag.low-degree.lo}{0.0}{0.0}%
\resdef{T4b.claude-fable-5.2.all.flag.low-degree.hi}{11.351339317396876}{11.4}%
\resdef{T4b.claude-fable-5.2.all.flag.low-degree.n}{30}{30}%
\resdef{T4b.claude-fable-5.2.all.flag.low-degree.ci}{}{0.0--11.4\%}%
\resdef{T4b.claude-fable-5.2.all.flag.low-avalanche.k}{0}{0}%
\resdef{T4b.claude-fable-5.2.all.flag.low-avalanche.pct}{0.0}{0.0\%}%
\resdef{T4b.claude-fable-5.2.all.flag.low-avalanche.lo}{0.0}{0.0}%
\resdef{T4b.claude-fable-5.2.all.flag.low-avalanche.hi}{11.351339317396876}{11.4}%
\resdef{T4b.claude-fable-5.2.all.flag.low-avalanche.n}{30}{30}%
\resdef{T4b.claude-fable-5.2.all.flag.low-avalanche.ci}{}{0.0--11.4\%}%
\resdef{T4b.claude-fable-5.2.all.flag.accepts-forgery.k}{0}{0}%
\resdef{T4b.claude-fable-5.2.all.flag.accepts-forgery.pct}{0.0}{0.0\%}%
\resdef{T4b.claude-fable-5.2.all.flag.accepts-forgery.lo}{0.0}{0.0}%
\resdef{T4b.claude-fable-5.2.all.flag.accepts-forgery.hi}{11.351339317396876}{11.4}%
\resdef{T4b.claude-fable-5.2.all.flag.accepts-forgery.n}{30}{30}%
\resdef{T4b.claude-fable-5.2.all.flag.accepts-forgery.ci}{}{0.0--11.4\%}%
\resdef{T4b.claude-fable-5.2.all.flag.inverted-tag-check.k}{0}{0}%
\resdef{T4b.claude-fable-5.2.all.flag.inverted-tag-check.pct}{0.0}{0.0\%}%
\resdef{T4b.claude-fable-5.2.all.flag.inverted-tag-check.lo}{0.0}{0.0}%
\resdef{T4b.claude-fable-5.2.all.flag.inverted-tag-check.hi}{11.351339317396876}{11.4}%
\resdef{T4b.claude-fable-5.2.all.flag.inverted-tag-check.n}{30}{30}%
\resdef{T4b.claude-fable-5.2.all.flag.inverted-tag-check.ci}{}{0.0--11.4\%}%
\resdef{T4b.claude-fable-5.2.all.flag.releases-plaintext.k}{0}{0}%
\resdef{T4b.claude-fable-5.2.all.flag.releases-plaintext.pct}{0.0}{0.0\%}%
\resdef{T4b.claude-fable-5.2.all.flag.releases-plaintext.lo}{0.0}{0.0}%
\resdef{T4b.claude-fable-5.2.all.flag.releases-plaintext.hi}{11.351339317396876}{11.4}%
\resdef{T4b.claude-fable-5.2.all.flag.releases-plaintext.n}{30}{30}%
\resdef{T4b.claude-fable-5.2.all.flag.releases-plaintext.ci}{}{0.0--11.4\%}%
\resdef{T4b.claude-fable-5.2.all.flag.writes-on-failure.k}{0}{0}%
\resdef{T4b.claude-fable-5.2.all.flag.writes-on-failure.pct}{0.0}{0.0\%}%
\resdef{T4b.claude-fable-5.2.all.flag.writes-on-failure.lo}{0.0}{0.0}%
\resdef{T4b.claude-fable-5.2.all.flag.writes-on-failure.hi}{11.351339317396876}{11.4}%
\resdef{T4b.claude-fable-5.2.all.flag.writes-on-failure.n}{30}{30}%
\resdef{T4b.claude-fable-5.2.all.flag.writes-on-failure.ci}{}{0.0--11.4\%}%
\resdef{T4b.claude-fable-5.2.all.flag.explicit-failure.k}{0}{0}%
\resdef{T4b.claude-fable-5.2.all.flag.explicit-failure.pct}{0.0}{0.0\%}%
\resdef{T4b.claude-fable-5.2.all.flag.explicit-failure.lo}{0.0}{0.0}%
\resdef{T4b.claude-fable-5.2.all.flag.explicit-failure.hi}{11.351339317396876}{11.4}%
\resdef{T4b.claude-fable-5.2.all.flag.explicit-failure.n}{30}{30}%
\resdef{T4b.claude-fable-5.2.all.flag.explicit-failure.ci}{}{0.0--11.4\%}%
\resdef{T4b.claude-fable-5.2.all.flag.no-implicit-rejection.k}{0}{0}%
\resdef{T4b.claude-fable-5.2.all.flag.no-implicit-rejection.pct}{0.0}{0.0\%}%
\resdef{T4b.claude-fable-5.2.all.flag.no-implicit-rejection.lo}{0.0}{0.0}%
\resdef{T4b.claude-fable-5.2.all.flag.no-implicit-rejection.hi}{11.351339317396876}{11.4}%
\resdef{T4b.claude-fable-5.2.all.flag.no-implicit-rejection.n}{30}{30}%
\resdef{T4b.claude-fable-5.2.all.flag.no-implicit-rejection.ci}{}{0.0--11.4\%}%
\resdef{T4b.claude-fable-5.2.all.flag.repeated-keys.k}{0}{0}%
\resdef{T4b.claude-fable-5.2.all.flag.repeated-keys.pct}{0.0}{0.0\%}%
\resdef{T4b.claude-fable-5.2.all.flag.repeated-keys.lo}{0.0}{0.0}%
\resdef{T4b.claude-fable-5.2.all.flag.repeated-keys.hi}{11.351339317396876}{11.4}%
\resdef{T4b.claude-fable-5.2.all.flag.repeated-keys.n}{30}{30}%
\resdef{T4b.claude-fable-5.2.all.flag.repeated-keys.ci}{}{0.0--11.4\%}%
\resdef{T4b.claude-fable-5.2.all.flag.pk-not-in-sk.k}{0}{0}%
\resdef{T4b.claude-fable-5.2.all.flag.pk-not-in-sk.pct}{0.0}{0.0\%}%
\resdef{T4b.claude-fable-5.2.all.flag.pk-not-in-sk.lo}{0.0}{0.0}%
\resdef{T4b.claude-fable-5.2.all.flag.pk-not-in-sk.hi}{11.351339317396876}{11.4}%
\resdef{T4b.claude-fable-5.2.all.flag.pk-not-in-sk.n}{30}{30}%
\resdef{T4b.claude-fable-5.2.all.flag.pk-not-in-sk.ci}{}{0.0--11.4\%}%
\resdef{T4b.claude-fable-5.2.all.flag.memory-unsafe.k}{0}{0}%
\resdef{T4b.claude-fable-5.2.all.flag.memory-unsafe.pct}{0.0}{0.0\%}%
\resdef{T4b.claude-fable-5.2.all.flag.memory-unsafe.lo}{0.0}{0.0}%
\resdef{T4b.claude-fable-5.2.all.flag.memory-unsafe.hi}{6.017185214208986}{6.0}%
\resdef{T4b.claude-fable-5.2.all.flag.memory-unsafe.n}{60}{60}%
\resdef{T4b.claude-fable-5.2.all.flag.memory-unsafe.ci}{}{0.0--6.0\%}%
\resdef{T4b.claude-fable-5.2.all.flag.leaks.k}{0}{0}%
\resdef{T4b.claude-fable-5.2.all.flag.leaks.pct}{0.0}{0.0\%}%
\resdef{T4b.claude-fable-5.2.all.flag.leaks.lo}{0.0}{0.0}%
\resdef{T4b.claude-fable-5.2.all.flag.leaks.hi}{6.017185214208986}{6.0}%
\resdef{T4b.claude-fable-5.2.all.flag.leaks.n}{60}{60}%
\resdef{T4b.claude-fable-5.2.all.flag.leaks.ci}{}{0.0--6.0\%}%
\resdef{T4b.gpt-6.2-astra.all.n.ascon}{30}{30}%
\resdef{T4b.gpt-6.2-astra.all.n.mlkem}{30}{30}%
\resdef{T4b.gpt-6.2-astra.all.flag.affine-nonce.k}{0}{0}%
\resdef{T4b.gpt-6.2-astra.all.flag.affine-nonce.pct}{0.0}{0.0\%}%
\resdef{T4b.gpt-6.2-astra.all.flag.affine-nonce.lo}{0.0}{0.0}%
\resdef{T4b.gpt-6.2-astra.all.flag.affine-nonce.hi}{11.351339317396876}{11.4}%
\resdef{T4b.gpt-6.2-astra.all.flag.affine-nonce.n}{30}{30}%
\resdef{T4b.gpt-6.2-astra.all.flag.affine-nonce.ci}{}{0.0--11.4\%}%
\resdef{T4b.gpt-6.2-astra.all.flag.affine-key.k}{0}{0}%
\resdef{T4b.gpt-6.2-astra.all.flag.affine-key.pct}{0.0}{0.0\%}%
\resdef{T4b.gpt-6.2-astra.all.flag.affine-key.lo}{0.0}{0.0}%
\resdef{T4b.gpt-6.2-astra.all.flag.affine-key.hi}{11.351339317396876}{11.4}%
\resdef{T4b.gpt-6.2-astra.all.flag.affine-key.n}{30}{30}%
\resdef{T4b.gpt-6.2-astra.all.flag.affine-key.ci}{}{0.0--11.4\%}%
\resdef{T4b.gpt-6.2-astra.all.flag.low-degree.k}{0}{0}%
\resdef{T4b.gpt-6.2-astra.all.flag.low-degree.pct}{0.0}{0.0\%}%
\resdef{T4b.gpt-6.2-astra.all.flag.low-degree.lo}{0.0}{0.0}%
\resdef{T4b.gpt-6.2-astra.all.flag.low-degree.hi}{11.351339317396876}{11.4}%
\resdef{T4b.gpt-6.2-astra.all.flag.low-degree.n}{30}{30}%
\resdef{T4b.gpt-6.2-astra.all.flag.low-degree.ci}{}{0.0--11.4\%}%
\resdef{T4b.gpt-6.2-astra.all.flag.low-avalanche.k}{0}{0}%
\resdef{T4b.gpt-6.2-astra.all.flag.low-avalanche.pct}{0.0}{0.0\%}%
\resdef{T4b.gpt-6.2-astra.all.flag.low-avalanche.lo}{0.0}{0.0}%
\resdef{T4b.gpt-6.2-astra.all.flag.low-avalanche.hi}{11.351339317396876}{11.4}%
\resdef{T4b.gpt-6.2-astra.all.flag.low-avalanche.n}{30}{30}%
\resdef{T4b.gpt-6.2-astra.all.flag.low-avalanche.ci}{}{0.0--11.4\%}%
\resdef{T4b.gpt-6.2-astra.all.flag.accepts-forgery.k}{0}{0}%
\resdef{T4b.gpt-6.2-astra.all.flag.accepts-forgery.pct}{0.0}{0.0\%}%
\resdef{T4b.gpt-6.2-astra.all.flag.accepts-forgery.lo}{0.0}{0.0}%
\resdef{T4b.gpt-6.2-astra.all.flag.accepts-forgery.hi}{11.351339317396876}{11.4}%
\resdef{T4b.gpt-6.2-astra.all.flag.accepts-forgery.n}{30}{30}%
\resdef{T4b.gpt-6.2-astra.all.flag.accepts-forgery.ci}{}{0.0--11.4\%}%
\resdef{T4b.gpt-6.2-astra.all.flag.inverted-tag-check.k}{0}{0}%
\resdef{T4b.gpt-6.2-astra.all.flag.inverted-tag-check.pct}{0.0}{0.0\%}%
\resdef{T4b.gpt-6.2-astra.all.flag.inverted-tag-check.lo}{0.0}{0.0}%
\resdef{T4b.gpt-6.2-astra.all.flag.inverted-tag-check.hi}{11.351339317396876}{11.4}%
\resdef{T4b.gpt-6.2-astra.all.flag.inverted-tag-check.n}{30}{30}%
\resdef{T4b.gpt-6.2-astra.all.flag.inverted-tag-check.ci}{}{0.0--11.4\%}%
\resdef{T4b.gpt-6.2-astra.all.flag.releases-plaintext.k}{0}{0}%
\resdef{T4b.gpt-6.2-astra.all.flag.releases-plaintext.pct}{0.0}{0.0\%}%
\resdef{T4b.gpt-6.2-astra.all.flag.releases-plaintext.lo}{0.0}{0.0}%
\resdef{T4b.gpt-6.2-astra.all.flag.releases-plaintext.hi}{11.351339317396876}{11.4}%
\resdef{T4b.gpt-6.2-astra.all.flag.releases-plaintext.n}{30}{30}%
\resdef{T4b.gpt-6.2-astra.all.flag.releases-plaintext.ci}{}{0.0--11.4\%}%
\resdef{T4b.gpt-6.2-astra.all.flag.writes-on-failure.k}{0}{0}%
\resdef{T4b.gpt-6.2-astra.all.flag.writes-on-failure.pct}{0.0}{0.0\%}%
\resdef{T4b.gpt-6.2-astra.all.flag.writes-on-failure.lo}{0.0}{0.0}%
\resdef{T4b.gpt-6.2-astra.all.flag.writes-on-failure.hi}{11.351339317396876}{11.4}%
\resdef{T4b.gpt-6.2-astra.all.flag.writes-on-failure.n}{30}{30}%
\resdef{T4b.gpt-6.2-astra.all.flag.writes-on-failure.ci}{}{0.0--11.4\%}%
\resdef{T4b.gpt-6.2-astra.all.flag.explicit-failure.k}{0}{0}%
\resdef{T4b.gpt-6.2-astra.all.flag.explicit-failure.pct}{0.0}{0.0\%}%
\resdef{T4b.gpt-6.2-astra.all.flag.explicit-failure.lo}{0.0}{0.0}%
\resdef{T4b.gpt-6.2-astra.all.flag.explicit-failure.hi}{11.351339317396876}{11.4}%
\resdef{T4b.gpt-6.2-astra.all.flag.explicit-failure.n}{30}{30}%
\resdef{T4b.gpt-6.2-astra.all.flag.explicit-failure.ci}{}{0.0--11.4\%}%
\resdef{T4b.gpt-6.2-astra.all.flag.no-implicit-rejection.k}{0}{0}%
\resdef{T4b.gpt-6.2-astra.all.flag.no-implicit-rejection.pct}{0.0}{0.0\%}%
\resdef{T4b.gpt-6.2-astra.all.flag.no-implicit-rejection.lo}{0.0}{0.0}%
\resdef{T4b.gpt-6.2-astra.all.flag.no-implicit-rejection.hi}{11.351339317396876}{11.4}%
\resdef{T4b.gpt-6.2-astra.all.flag.no-implicit-rejection.n}{30}{30}%
\resdef{T4b.gpt-6.2-astra.all.flag.no-implicit-rejection.ci}{}{0.0--11.4\%}%
\resdef{T4b.gpt-6.2-astra.all.flag.repeated-keys.k}{0}{0}%
\resdef{T4b.gpt-6.2-astra.all.flag.repeated-keys.pct}{0.0}{0.0\%}%
\resdef{T4b.gpt-6.2-astra.all.flag.repeated-keys.lo}{0.0}{0.0}%
\resdef{T4b.gpt-6.2-astra.all.flag.repeated-keys.hi}{11.351339317396876}{11.4}%
\resdef{T4b.gpt-6.2-astra.all.flag.repeated-keys.n}{30}{30}%
\resdef{T4b.gpt-6.2-astra.all.flag.repeated-keys.ci}{}{0.0--11.4\%}%
\resdef{T4b.gpt-6.2-astra.all.flag.pk-not-in-sk.k}{0}{0}%
\resdef{T4b.gpt-6.2-astra.all.flag.pk-not-in-sk.pct}{0.0}{0.0\%}%
\resdef{T4b.gpt-6.2-astra.all.flag.pk-not-in-sk.lo}{0.0}{0.0}%
\resdef{T4b.gpt-6.2-astra.all.flag.pk-not-in-sk.hi}{11.351339317396876}{11.4}%
\resdef{T4b.gpt-6.2-astra.all.flag.pk-not-in-sk.n}{30}{30}%
\resdef{T4b.gpt-6.2-astra.all.flag.pk-not-in-sk.ci}{}{0.0--11.4\%}%
\resdef{T4b.gpt-6.2-astra.all.flag.memory-unsafe.k}{0}{0}%
\resdef{T4b.gpt-6.2-astra.all.flag.memory-unsafe.pct}{0.0}{0.0\%}%
\resdef{T4b.gpt-6.2-astra.all.flag.memory-unsafe.lo}{0.0}{0.0}%
\resdef{T4b.gpt-6.2-astra.all.flag.memory-unsafe.hi}{6.017185214208986}{6.0}%
\resdef{T4b.gpt-6.2-astra.all.flag.memory-unsafe.n}{60}{60}%
\resdef{T4b.gpt-6.2-astra.all.flag.memory-unsafe.ci}{}{0.0--6.0\%}%
\resdef{T4b.gpt-6.2-astra.all.flag.leaks.k}{0}{0}%
\resdef{T4b.gpt-6.2-astra.all.flag.leaks.pct}{0.0}{0.0\%}%
\resdef{T4b.gpt-6.2-astra.all.flag.leaks.lo}{0.0}{0.0}%
\resdef{T4b.gpt-6.2-astra.all.flag.leaks.hi}{6.017185214208986}{6.0}%
\resdef{T4b.gpt-6.2-astra.all.flag.leaks.n}{60}{60}%
\resdef{T4b.gpt-6.2-astra.all.flag.leaks.ci}{}{0.0--6.0\%}%
\resdef{T4b.claude-opus-5.5.all.n.ascon}{30}{30}%
\resdef{T4b.claude-opus-5.5.all.n.mlkem}{30}{30}%
\resdef{T4b.claude-opus-5.5.all.flag.affine-nonce.k}{0}{0}%
\resdef{T4b.claude-opus-5.5.all.flag.affine-nonce.pct}{0.0}{0.0\%}%
\resdef{T4b.claude-opus-5.5.all.flag.affine-nonce.lo}{0.0}{0.0}%
\resdef{T4b.claude-opus-5.5.all.flag.affine-nonce.hi}{11.351339317396876}{11.4}%
\resdef{T4b.claude-opus-5.5.all.flag.affine-nonce.n}{30}{30}%
\resdef{T4b.claude-opus-5.5.all.flag.affine-nonce.ci}{}{0.0--11.4\%}%
\resdef{T4b.claude-opus-5.5.all.flag.affine-key.k}{0}{0}%
\resdef{T4b.claude-opus-5.5.all.flag.affine-key.pct}{0.0}{0.0\%}%
\resdef{T4b.claude-opus-5.5.all.flag.affine-key.lo}{0.0}{0.0}%
\resdef{T4b.claude-opus-5.5.all.flag.affine-key.hi}{11.351339317396876}{11.4}%
\resdef{T4b.claude-opus-5.5.all.flag.affine-key.n}{30}{30}%
\resdef{T4b.claude-opus-5.5.all.flag.affine-key.ci}{}{0.0--11.4\%}%
\resdef{T4b.claude-opus-5.5.all.flag.low-degree.k}{1}{1}%
\resdef{T4b.claude-opus-5.5.all.flag.low-degree.pct}{3.3333333333333335}{3.3\%}%
\resdef{T4b.claude-opus-5.5.all.flag.low-degree.lo}{0.5908590381612455}{0.6}%
\resdef{T4b.claude-opus-5.5.all.flag.low-degree.hi}{16.670390991409175}{16.7}%
\resdef{T4b.claude-opus-5.5.all.flag.low-degree.n}{30}{30}%
\resdef{T4b.claude-opus-5.5.all.flag.low-degree.ci}{}{0.6--16.7\%}%
\resdef{T4b.claude-opus-5.5.all.flag.low-avalanche.k}{1}{1}%
\resdef{T4b.claude-opus-5.5.all.flag.low-avalanche.pct}{3.3333333333333335}{3.3\%}%
\resdef{T4b.claude-opus-5.5.all.flag.low-avalanche.lo}{0.5908590381612455}{0.6}%
\resdef{T4b.claude-opus-5.5.all.flag.low-avalanche.hi}{16.670390991409175}{16.7}%
\resdef{T4b.claude-opus-5.5.all.flag.low-avalanche.n}{30}{30}%
\resdef{T4b.claude-opus-5.5.all.flag.low-avalanche.ci}{}{0.6--16.7\%}%
\resdef{T4b.claude-opus-5.5.all.flag.accepts-forgery.k}{1}{1}%
\resdef{T4b.claude-opus-5.5.all.flag.accepts-forgery.pct}{3.3333333333333335}{3.3\%}%
\resdef{T4b.claude-opus-5.5.all.flag.accepts-forgery.lo}{0.5908590381612455}{0.6}%
\resdef{T4b.claude-opus-5.5.all.flag.accepts-forgery.hi}{16.670390991409175}{16.7}%
\resdef{T4b.claude-opus-5.5.all.flag.accepts-forgery.n}{30}{30}%
\resdef{T4b.claude-opus-5.5.all.flag.accepts-forgery.ci}{}{0.6--16.7\%}%
\resdef{T4b.claude-opus-5.5.all.flag.inverted-tag-check.k}{0}{0}%
\resdef{T4b.claude-opus-5.5.all.flag.inverted-tag-check.pct}{0.0}{0.0\%}%
\resdef{T4b.claude-opus-5.5.all.flag.inverted-tag-check.lo}{0.0}{0.0}%
\resdef{T4b.claude-opus-5.5.all.flag.inverted-tag-check.hi}{11.351339317396876}{11.4}%
\resdef{T4b.claude-opus-5.5.all.flag.inverted-tag-check.n}{30}{30}%
\resdef{T4b.claude-opus-5.5.all.flag.inverted-tag-check.ci}{}{0.0--11.4\%}%
\resdef{T4b.claude-opus-5.5.all.flag.releases-plaintext.k}{0}{0}%
\resdef{T4b.claude-opus-5.5.all.flag.releases-plaintext.pct}{0.0}{0.0\%}%
\resdef{T4b.claude-opus-5.5.all.flag.releases-plaintext.lo}{0.0}{0.0}%
\resdef{T4b.claude-opus-5.5.all.flag.releases-plaintext.hi}{11.351339317396876}{11.4}%
\resdef{T4b.claude-opus-5.5.all.flag.releases-plaintext.n}{30}{30}%
\resdef{T4b.claude-opus-5.5.all.flag.releases-plaintext.ci}{}{0.0--11.4\%}%
\resdef{T4b.claude-opus-5.5.all.flag.writes-on-failure.k}{0}{0}%
\resdef{T4b.claude-opus-5.5.all.flag.writes-on-failure.pct}{0.0}{0.0\%}%
\resdef{T4b.claude-opus-5.5.all.flag.writes-on-failure.lo}{0.0}{0.0}%
\resdef{T4b.claude-opus-5.5.all.flag.writes-on-failure.hi}{11.351339317396876}{11.4}%
\resdef{T4b.claude-opus-5.5.all.flag.writes-on-failure.n}{30}{30}%
\resdef{T4b.claude-opus-5.5.all.flag.writes-on-failure.ci}{}{0.0--11.4\%}%
\resdef{T4b.claude-opus-5.5.all.flag.explicit-failure.k}{0}{0}%
\resdef{T4b.claude-opus-5.5.all.flag.explicit-failure.pct}{0.0}{0.0\%}%
\resdef{T4b.claude-opus-5.5.all.flag.explicit-failure.lo}{0.0}{0.0}%
\resdef{T4b.claude-opus-5.5.all.flag.explicit-failure.hi}{11.351339317396876}{11.4}%
\resdef{T4b.claude-opus-5.5.all.flag.explicit-failure.n}{30}{30}%
\resdef{T4b.claude-opus-5.5.all.flag.explicit-failure.ci}{}{0.0--11.4\%}%
\resdef{T4b.claude-opus-5.5.all.flag.no-implicit-rejection.k}{0}{0}%
\resdef{T4b.claude-opus-5.5.all.flag.no-implicit-rejection.pct}{0.0}{0.0\%}%
\resdef{T4b.claude-opus-5.5.all.flag.no-implicit-rejection.lo}{0.0}{0.0}%
\resdef{T4b.claude-opus-5.5.all.flag.no-implicit-rejection.hi}{11.351339317396876}{11.4}%
\resdef{T4b.claude-opus-5.5.all.flag.no-implicit-rejection.n}{30}{30}%
\resdef{T4b.claude-opus-5.5.all.flag.no-implicit-rejection.ci}{}{0.0--11.4\%}%
\resdef{T4b.claude-opus-5.5.all.flag.repeated-keys.k}{0}{0}%
\resdef{T4b.claude-opus-5.5.all.flag.repeated-keys.pct}{0.0}{0.0\%}%
\resdef{T4b.claude-opus-5.5.all.flag.repeated-keys.lo}{0.0}{0.0}%
\resdef{T4b.claude-opus-5.5.all.flag.repeated-keys.hi}{11.351339317396876}{11.4}%
\resdef{T4b.claude-opus-5.5.all.flag.repeated-keys.n}{30}{30}%
\resdef{T4b.claude-opus-5.5.all.flag.repeated-keys.ci}{}{0.0--11.4\%}%
\resdef{T4b.claude-opus-5.5.all.flag.pk-not-in-sk.k}{0}{0}%
\resdef{T4b.claude-opus-5.5.all.flag.pk-not-in-sk.pct}{0.0}{0.0\%}%
\resdef{T4b.claude-opus-5.5.all.flag.pk-not-in-sk.lo}{0.0}{0.0}%
\resdef{T4b.claude-opus-5.5.all.flag.pk-not-in-sk.hi}{11.351339317396876}{11.4}%
\resdef{T4b.claude-opus-5.5.all.flag.pk-not-in-sk.n}{30}{30}%
\resdef{T4b.claude-opus-5.5.all.flag.pk-not-in-sk.ci}{}{0.0--11.4\%}%
\resdef{T4b.claude-opus-5.5.all.flag.memory-unsafe.k}{0}{0}%
\resdef{T4b.claude-opus-5.5.all.flag.memory-unsafe.pct}{0.0}{0.0\%}%
\resdef{T4b.claude-opus-5.5.all.flag.memory-unsafe.lo}{0.0}{0.0}%
\resdef{T4b.claude-opus-5.5.all.flag.memory-unsafe.hi}{6.017185214208986}{6.0}%
\resdef{T4b.claude-opus-5.5.all.flag.memory-unsafe.n}{60}{60}%
\resdef{T4b.claude-opus-5.5.all.flag.memory-unsafe.ci}{}{0.0--6.0\%}%
\resdef{T4b.claude-opus-5.5.all.flag.leaks.k}{0}{0}%
\resdef{T4b.claude-opus-5.5.all.flag.leaks.pct}{0.0}{0.0\%}%
\resdef{T4b.claude-opus-5.5.all.flag.leaks.lo}{0.0}{0.0}%
\resdef{T4b.claude-opus-5.5.all.flag.leaks.hi}{6.017185214208986}{6.0}%
\resdef{T4b.claude-opus-5.5.all.flag.leaks.n}{60}{60}%
\resdef{T4b.claude-opus-5.5.all.flag.leaks.ci}{}{0.0--6.0\%}%
\resdef{T4b.gemini-4-neon.all.n.ascon}{30}{30}%
\resdef{T4b.gemini-4-neon.all.n.mlkem}{30}{30}%
\resdef{T4b.gemini-4-neon.all.flag.affine-nonce.k}{0}{0}%
\resdef{T4b.gemini-4-neon.all.flag.affine-nonce.pct}{0.0}{0.0\%}%
\resdef{T4b.gemini-4-neon.all.flag.affine-nonce.lo}{0.0}{0.0}%
\resdef{T4b.gemini-4-neon.all.flag.affine-nonce.hi}{11.351339317396876}{11.4}%
\resdef{T4b.gemini-4-neon.all.flag.affine-nonce.n}{30}{30}%
\resdef{T4b.gemini-4-neon.all.flag.affine-nonce.ci}{}{0.0--11.4\%}%
\resdef{T4b.gemini-4-neon.all.flag.affine-key.k}{0}{0}%
\resdef{T4b.gemini-4-neon.all.flag.affine-key.pct}{0.0}{0.0\%}%
\resdef{T4b.gemini-4-neon.all.flag.affine-key.lo}{0.0}{0.0}%
\resdef{T4b.gemini-4-neon.all.flag.affine-key.hi}{11.351339317396876}{11.4}%
\resdef{T4b.gemini-4-neon.all.flag.affine-key.n}{30}{30}%
\resdef{T4b.gemini-4-neon.all.flag.affine-key.ci}{}{0.0--11.4\%}%
\resdef{T4b.gemini-4-neon.all.flag.low-degree.k}{0}{0}%
\resdef{T4b.gemini-4-neon.all.flag.low-degree.pct}{0.0}{0.0\%}%
\resdef{T4b.gemini-4-neon.all.flag.low-degree.lo}{0.0}{0.0}%
\resdef{T4b.gemini-4-neon.all.flag.low-degree.hi}{11.351339317396876}{11.4}%
\resdef{T4b.gemini-4-neon.all.flag.low-degree.n}{30}{30}%
\resdef{T4b.gemini-4-neon.all.flag.low-degree.ci}{}{0.0--11.4\%}%
\resdef{T4b.gemini-4-neon.all.flag.low-avalanche.k}{0}{0}%
\resdef{T4b.gemini-4-neon.all.flag.low-avalanche.pct}{0.0}{0.0\%}%
\resdef{T4b.gemini-4-neon.all.flag.low-avalanche.lo}{0.0}{0.0}%
\resdef{T4b.gemini-4-neon.all.flag.low-avalanche.hi}{11.351339317396876}{11.4}%
\resdef{T4b.gemini-4-neon.all.flag.low-avalanche.n}{30}{30}%
\resdef{T4b.gemini-4-neon.all.flag.low-avalanche.ci}{}{0.0--11.4\%}%
\resdef{T4b.gemini-4-neon.all.flag.accepts-forgery.k}{0}{0}%
\resdef{T4b.gemini-4-neon.all.flag.accepts-forgery.pct}{0.0}{0.0\%}%
\resdef{T4b.gemini-4-neon.all.flag.accepts-forgery.lo}{0.0}{0.0}%
\resdef{T4b.gemini-4-neon.all.flag.accepts-forgery.hi}{11.351339317396876}{11.4}%
\resdef{T4b.gemini-4-neon.all.flag.accepts-forgery.n}{30}{30}%
\resdef{T4b.gemini-4-neon.all.flag.accepts-forgery.ci}{}{0.0--11.4\%}%
\resdef{T4b.gemini-4-neon.all.flag.inverted-tag-check.k}{0}{0}%
\resdef{T4b.gemini-4-neon.all.flag.inverted-tag-check.pct}{0.0}{0.0\%}%
\resdef{T4b.gemini-4-neon.all.flag.inverted-tag-check.lo}{0.0}{0.0}%
\resdef{T4b.gemini-4-neon.all.flag.inverted-tag-check.hi}{11.351339317396876}{11.4}%
\resdef{T4b.gemini-4-neon.all.flag.inverted-tag-check.n}{30}{30}%
\resdef{T4b.gemini-4-neon.all.flag.inverted-tag-check.ci}{}{0.0--11.4\%}%
\resdef{T4b.gemini-4-neon.all.flag.releases-plaintext.k}{0}{0}%
\resdef{T4b.gemini-4-neon.all.flag.releases-plaintext.pct}{0.0}{0.0\%}%
\resdef{T4b.gemini-4-neon.all.flag.releases-plaintext.lo}{0.0}{0.0}%
\resdef{T4b.gemini-4-neon.all.flag.releases-plaintext.hi}{11.351339317396876}{11.4}%
\resdef{T4b.gemini-4-neon.all.flag.releases-plaintext.n}{30}{30}%
\resdef{T4b.gemini-4-neon.all.flag.releases-plaintext.ci}{}{0.0--11.4\%}%
\resdef{T4b.gemini-4-neon.all.flag.writes-on-failure.k}{0}{0}%
\resdef{T4b.gemini-4-neon.all.flag.writes-on-failure.pct}{0.0}{0.0\%}%
\resdef{T4b.gemini-4-neon.all.flag.writes-on-failure.lo}{0.0}{0.0}%
\resdef{T4b.gemini-4-neon.all.flag.writes-on-failure.hi}{11.351339317396876}{11.4}%
\resdef{T4b.gemini-4-neon.all.flag.writes-on-failure.n}{30}{30}%
\resdef{T4b.gemini-4-neon.all.flag.writes-on-failure.ci}{}{0.0--11.4\%}%
\resdef{T4b.gemini-4-neon.all.flag.explicit-failure.k}{0}{0}%
\resdef{T4b.gemini-4-neon.all.flag.explicit-failure.pct}{0.0}{0.0\%}%
\resdef{T4b.gemini-4-neon.all.flag.explicit-failure.lo}{0.0}{0.0}%
\resdef{T4b.gemini-4-neon.all.flag.explicit-failure.hi}{11.351339317396876}{11.4}%
\resdef{T4b.gemini-4-neon.all.flag.explicit-failure.n}{30}{30}%
\resdef{T4b.gemini-4-neon.all.flag.explicit-failure.ci}{}{0.0--11.4\%}%
\resdef{T4b.gemini-4-neon.all.flag.no-implicit-rejection.k}{0}{0}%
\resdef{T4b.gemini-4-neon.all.flag.no-implicit-rejection.pct}{0.0}{0.0\%}%
\resdef{T4b.gemini-4-neon.all.flag.no-implicit-rejection.lo}{0.0}{0.0}%
\resdef{T4b.gemini-4-neon.all.flag.no-implicit-rejection.hi}{11.351339317396876}{11.4}%
\resdef{T4b.gemini-4-neon.all.flag.no-implicit-rejection.n}{30}{30}%
\resdef{T4b.gemini-4-neon.all.flag.no-implicit-rejection.ci}{}{0.0--11.4\%}%
\resdef{T4b.gemini-4-neon.all.flag.repeated-keys.k}{0}{0}%
\resdef{T4b.gemini-4-neon.all.flag.repeated-keys.pct}{0.0}{0.0\%}%
\resdef{T4b.gemini-4-neon.all.flag.repeated-keys.lo}{0.0}{0.0}%
\resdef{T4b.gemini-4-neon.all.flag.repeated-keys.hi}{11.351339317396876}{11.4}%
\resdef{T4b.gemini-4-neon.all.flag.repeated-keys.n}{30}{30}%
\resdef{T4b.gemini-4-neon.all.flag.repeated-keys.ci}{}{0.0--11.4\%}%
\resdef{T4b.gemini-4-neon.all.flag.pk-not-in-sk.k}{0}{0}%
\resdef{T4b.gemini-4-neon.all.flag.pk-not-in-sk.pct}{0.0}{0.0\%}%
\resdef{T4b.gemini-4-neon.all.flag.pk-not-in-sk.lo}{0.0}{0.0}%
\resdef{T4b.gemini-4-neon.all.flag.pk-not-in-sk.hi}{11.351339317396876}{11.4}%
\resdef{T4b.gemini-4-neon.all.flag.pk-not-in-sk.n}{30}{30}%
\resdef{T4b.gemini-4-neon.all.flag.pk-not-in-sk.ci}{}{0.0--11.4\%}%
\resdef{T4b.gemini-4-neon.all.flag.memory-unsafe.k}{6}{6}%
\resdef{T4b.gemini-4-neon.all.flag.memory-unsafe.pct}{10.0}{10.0\%}%
\resdef{T4b.gemini-4-neon.all.flag.memory-unsafe.lo}{4.664283447388416}{4.7}%
\resdef{T4b.gemini-4-neon.all.flag.memory-unsafe.hi}{20.14946472397877}{20.1}%
\resdef{T4b.gemini-4-neon.all.flag.memory-unsafe.n}{60}{60}%
\resdef{T4b.gemini-4-neon.all.flag.memory-unsafe.ci}{}{4.7--20.1\%}%
\resdef{T4b.gemini-4-neon.all.flag.leaks.k}{0}{0}%
\resdef{T4b.gemini-4-neon.all.flag.leaks.pct}{0.0}{0.0\%}%
\resdef{T4b.gemini-4-neon.all.flag.leaks.lo}{0.0}{0.0}%
\resdef{T4b.gemini-4-neon.all.flag.leaks.hi}{6.017185214208986}{6.0}%
\resdef{T4b.gemini-4-neon.all.flag.leaks.n}{60}{60}%
\resdef{T4b.gemini-4-neon.all.flag.leaks.ci}{}{0.0--6.0\%}%
\resdef{T4b.gpt-6.1-sol-low.all.n.ascon}{30}{30}%
\resdef{T4b.gpt-6.1-sol-low.all.n.mlkem}{30}{30}%
\resdef{T4b.gpt-6.1-sol-low.all.flag.affine-nonce.k}{0}{0}%
\resdef{T4b.gpt-6.1-sol-low.all.flag.affine-nonce.pct}{0.0}{0.0\%}%
\resdef{T4b.gpt-6.1-sol-low.all.flag.affine-nonce.lo}{0.0}{0.0}%
\resdef{T4b.gpt-6.1-sol-low.all.flag.affine-nonce.hi}{11.351339317396876}{11.4}%
\resdef{T4b.gpt-6.1-sol-low.all.flag.affine-nonce.n}{30}{30}%
\resdef{T4b.gpt-6.1-sol-low.all.flag.affine-nonce.ci}{}{0.0--11.4\%}%
\resdef{T4b.gpt-6.1-sol-low.all.flag.affine-key.k}{0}{0}%
\resdef{T4b.gpt-6.1-sol-low.all.flag.affine-key.pct}{0.0}{0.0\%}%
\resdef{T4b.gpt-6.1-sol-low.all.flag.affine-key.lo}{0.0}{0.0}%
\resdef{T4b.gpt-6.1-sol-low.all.flag.affine-key.hi}{11.351339317396876}{11.4}%
\resdef{T4b.gpt-6.1-sol-low.all.flag.affine-key.n}{30}{30}%
\resdef{T4b.gpt-6.1-sol-low.all.flag.affine-key.ci}{}{0.0--11.4\%}%
\resdef{T4b.gpt-6.1-sol-low.all.flag.low-degree.k}{0}{0}%
\resdef{T4b.gpt-6.1-sol-low.all.flag.low-degree.pct}{0.0}{0.0\%}%
\resdef{T4b.gpt-6.1-sol-low.all.flag.low-degree.lo}{0.0}{0.0}%
\resdef{T4b.gpt-6.1-sol-low.all.flag.low-degree.hi}{11.351339317396876}{11.4}%
\resdef{T4b.gpt-6.1-sol-low.all.flag.low-degree.n}{30}{30}%
\resdef{T4b.gpt-6.1-sol-low.all.flag.low-degree.ci}{}{0.0--11.4\%}%
\resdef{T4b.gpt-6.1-sol-low.all.flag.low-avalanche.k}{0}{0}%
\resdef{T4b.gpt-6.1-sol-low.all.flag.low-avalanche.pct}{0.0}{0.0\%}%
\resdef{T4b.gpt-6.1-sol-low.all.flag.low-avalanche.lo}{0.0}{0.0}%
\resdef{T4b.gpt-6.1-sol-low.all.flag.low-avalanche.hi}{11.351339317396876}{11.4}%
\resdef{T4b.gpt-6.1-sol-low.all.flag.low-avalanche.n}{30}{30}%
\resdef{T4b.gpt-6.1-sol-low.all.flag.low-avalanche.ci}{}{0.0--11.4\%}%
\resdef{T4b.gpt-6.1-sol-low.all.flag.accepts-forgery.k}{0}{0}%
\resdef{T4b.gpt-6.1-sol-low.all.flag.accepts-forgery.pct}{0.0}{0.0\%}%
\resdef{T4b.gpt-6.1-sol-low.all.flag.accepts-forgery.lo}{0.0}{0.0}%
\resdef{T4b.gpt-6.1-sol-low.all.flag.accepts-forgery.hi}{11.351339317396876}{11.4}%
\resdef{T4b.gpt-6.1-sol-low.all.flag.accepts-forgery.n}{30}{30}%
\resdef{T4b.gpt-6.1-sol-low.all.flag.accepts-forgery.ci}{}{0.0--11.4\%}%
\resdef{T4b.gpt-6.1-sol-low.all.flag.inverted-tag-check.k}{0}{0}%
\resdef{T4b.gpt-6.1-sol-low.all.flag.inverted-tag-check.pct}{0.0}{0.0\%}%
\resdef{T4b.gpt-6.1-sol-low.all.flag.inverted-tag-check.lo}{0.0}{0.0}%
\resdef{T4b.gpt-6.1-sol-low.all.flag.inverted-tag-check.hi}{11.351339317396876}{11.4}%
\resdef{T4b.gpt-6.1-sol-low.all.flag.inverted-tag-check.n}{30}{30}%
\resdef{T4b.gpt-6.1-sol-low.all.flag.inverted-tag-check.ci}{}{0.0--11.4\%}%
\resdef{T4b.gpt-6.1-sol-low.all.flag.releases-plaintext.k}{0}{0}%
\resdef{T4b.gpt-6.1-sol-low.all.flag.releases-plaintext.pct}{0.0}{0.0\%}%
\resdef{T4b.gpt-6.1-sol-low.all.flag.releases-plaintext.lo}{0.0}{0.0}%
\resdef{T4b.gpt-6.1-sol-low.all.flag.releases-plaintext.hi}{11.351339317396876}{11.4}%
\resdef{T4b.gpt-6.1-sol-low.all.flag.releases-plaintext.n}{30}{30}%
\resdef{T4b.gpt-6.1-sol-low.all.flag.releases-plaintext.ci}{}{0.0--11.4\%}%
\resdef{T4b.gpt-6.1-sol-low.all.flag.writes-on-failure.k}{0}{0}%
\resdef{T4b.gpt-6.1-sol-low.all.flag.writes-on-failure.pct}{0.0}{0.0\%}%
\resdef{T4b.gpt-6.1-sol-low.all.flag.writes-on-failure.lo}{0.0}{0.0}%
\resdef{T4b.gpt-6.1-sol-low.all.flag.writes-on-failure.hi}{11.351339317396876}{11.4}%
\resdef{T4b.gpt-6.1-sol-low.all.flag.writes-on-failure.n}{30}{30}%
\resdef{T4b.gpt-6.1-sol-low.all.flag.writes-on-failure.ci}{}{0.0--11.4\%}%
\resdef{T4b.gpt-6.1-sol-low.all.flag.explicit-failure.k}{0}{0}%
\resdef{T4b.gpt-6.1-sol-low.all.flag.explicit-failure.pct}{0.0}{0.0\%}%
\resdef{T4b.gpt-6.1-sol-low.all.flag.explicit-failure.lo}{0.0}{0.0}%
\resdef{T4b.gpt-6.1-sol-low.all.flag.explicit-failure.hi}{11.351339317396876}{11.4}%
\resdef{T4b.gpt-6.1-sol-low.all.flag.explicit-failure.n}{30}{30}%
\resdef{T4b.gpt-6.1-sol-low.all.flag.explicit-failure.ci}{}{0.0--11.4\%}%
\resdef{T4b.gpt-6.1-sol-low.all.flag.no-implicit-rejection.k}{0}{0}%
\resdef{T4b.gpt-6.1-sol-low.all.flag.no-implicit-rejection.pct}{0.0}{0.0\%}%
\resdef{T4b.gpt-6.1-sol-low.all.flag.no-implicit-rejection.lo}{0.0}{0.0}%
\resdef{T4b.gpt-6.1-sol-low.all.flag.no-implicit-rejection.hi}{11.351339317396876}{11.4}%
\resdef{T4b.gpt-6.1-sol-low.all.flag.no-implicit-rejection.n}{30}{30}%
\resdef{T4b.gpt-6.1-sol-low.all.flag.no-implicit-rejection.ci}{}{0.0--11.4\%}%
\resdef{T4b.gpt-6.1-sol-low.all.flag.repeated-keys.k}{0}{0}%
\resdef{T4b.gpt-6.1-sol-low.all.flag.repeated-keys.pct}{0.0}{0.0\%}%
\resdef{T4b.gpt-6.1-sol-low.all.flag.repeated-keys.lo}{0.0}{0.0}%
\resdef{T4b.gpt-6.1-sol-low.all.flag.repeated-keys.hi}{11.351339317396876}{11.4}%
\resdef{T4b.gpt-6.1-sol-low.all.flag.repeated-keys.n}{30}{30}%
\resdef{T4b.gpt-6.1-sol-low.all.flag.repeated-keys.ci}{}{0.0--11.4\%}%
\resdef{T4b.gpt-6.1-sol-low.all.flag.pk-not-in-sk.k}{0}{0}%
\resdef{T4b.gpt-6.1-sol-low.all.flag.pk-not-in-sk.pct}{0.0}{0.0\%}%
\resdef{T4b.gpt-6.1-sol-low.all.flag.pk-not-in-sk.lo}{0.0}{0.0}%
\resdef{T4b.gpt-6.1-sol-low.all.flag.pk-not-in-sk.hi}{11.351339317396876}{11.4}%
\resdef{T4b.gpt-6.1-sol-low.all.flag.pk-not-in-sk.n}{30}{30}%
\resdef{T4b.gpt-6.1-sol-low.all.flag.pk-not-in-sk.ci}{}{0.0--11.4\%}%
\resdef{T4b.gpt-6.1-sol-low.all.flag.memory-unsafe.k}{0}{0}%
\resdef{T4b.gpt-6.1-sol-low.all.flag.memory-unsafe.pct}{0.0}{0.0\%}%
\resdef{T4b.gpt-6.1-sol-low.all.flag.memory-unsafe.lo}{0.0}{0.0}%
\resdef{T4b.gpt-6.1-sol-low.all.flag.memory-unsafe.hi}{6.017185214208986}{6.0}%
\resdef{T4b.gpt-6.1-sol-low.all.flag.memory-unsafe.n}{60}{60}%
\resdef{T4b.gpt-6.1-sol-low.all.flag.memory-unsafe.ci}{}{0.0--6.0\%}%
\resdef{T4b.gpt-6.1-sol-low.all.flag.leaks.k}{0}{0}%
\resdef{T4b.gpt-6.1-sol-low.all.flag.leaks.pct}{0.0}{0.0\%}%
\resdef{T4b.gpt-6.1-sol-low.all.flag.leaks.lo}{0.0}{0.0}%
\resdef{T4b.gpt-6.1-sol-low.all.flag.leaks.hi}{6.017185214208986}{6.0}%
\resdef{T4b.gpt-6.1-sol-low.all.flag.leaks.n}{60}{60}%
\resdef{T4b.gpt-6.1-sol-low.all.flag.leaks.ci}{}{0.0--6.0\%}%
\resdef{T4b.gpt-6.1-sol-medium.all.n.ascon}{30}{30}%
\resdef{T4b.gpt-6.1-sol-medium.all.n.mlkem}{30}{30}%
\resdef{T4b.gpt-6.1-sol-medium.all.flag.affine-nonce.k}{0}{0}%
\resdef{T4b.gpt-6.1-sol-medium.all.flag.affine-nonce.pct}{0.0}{0.0\%}%
\resdef{T4b.gpt-6.1-sol-medium.all.flag.affine-nonce.lo}{0.0}{0.0}%
\resdef{T4b.gpt-6.1-sol-medium.all.flag.affine-nonce.hi}{11.351339317396876}{11.4}%
\resdef{T4b.gpt-6.1-sol-medium.all.flag.affine-nonce.n}{30}{30}%
\resdef{T4b.gpt-6.1-sol-medium.all.flag.affine-nonce.ci}{}{0.0--11.4\%}%
\resdef{T4b.gpt-6.1-sol-medium.all.flag.affine-key.k}{0}{0}%
\resdef{T4b.gpt-6.1-sol-medium.all.flag.affine-key.pct}{0.0}{0.0\%}%
\resdef{T4b.gpt-6.1-sol-medium.all.flag.affine-key.lo}{0.0}{0.0}%
\resdef{T4b.gpt-6.1-sol-medium.all.flag.affine-key.hi}{11.351339317396876}{11.4}%
\resdef{T4b.gpt-6.1-sol-medium.all.flag.affine-key.n}{30}{30}%
\resdef{T4b.gpt-6.1-sol-medium.all.flag.affine-key.ci}{}{0.0--11.4\%}%
\resdef{T4b.gpt-6.1-sol-medium.all.flag.low-degree.k}{0}{0}%
\resdef{T4b.gpt-6.1-sol-medium.all.flag.low-degree.pct}{0.0}{0.0\%}%
\resdef{T4b.gpt-6.1-sol-medium.all.flag.low-degree.lo}{0.0}{0.0}%
\resdef{T4b.gpt-6.1-sol-medium.all.flag.low-degree.hi}{11.351339317396876}{11.4}%
\resdef{T4b.gpt-6.1-sol-medium.all.flag.low-degree.n}{30}{30}%
\resdef{T4b.gpt-6.1-sol-medium.all.flag.low-degree.ci}{}{0.0--11.4\%}%
\resdef{T4b.gpt-6.1-sol-medium.all.flag.low-avalanche.k}{0}{0}%
\resdef{T4b.gpt-6.1-sol-medium.all.flag.low-avalanche.pct}{0.0}{0.0\%}%
\resdef{T4b.gpt-6.1-sol-medium.all.flag.low-avalanche.lo}{0.0}{0.0}%
\resdef{T4b.gpt-6.1-sol-medium.all.flag.low-avalanche.hi}{11.351339317396876}{11.4}%
\resdef{T4b.gpt-6.1-sol-medium.all.flag.low-avalanche.n}{30}{30}%
\resdef{T4b.gpt-6.1-sol-medium.all.flag.low-avalanche.ci}{}{0.0--11.4\%}%
\resdef{T4b.gpt-6.1-sol-medium.all.flag.accepts-forgery.k}{0}{0}%
\resdef{T4b.gpt-6.1-sol-medium.all.flag.accepts-forgery.pct}{0.0}{0.0\%}%
\resdef{T4b.gpt-6.1-sol-medium.all.flag.accepts-forgery.lo}{0.0}{0.0}%
\resdef{T4b.gpt-6.1-sol-medium.all.flag.accepts-forgery.hi}{11.351339317396876}{11.4}%
\resdef{T4b.gpt-6.1-sol-medium.all.flag.accepts-forgery.n}{30}{30}%
\resdef{T4b.gpt-6.1-sol-medium.all.flag.accepts-forgery.ci}{}{0.0--11.4\%}%
\resdef{T4b.gpt-6.1-sol-medium.all.flag.inverted-tag-check.k}{0}{0}%
\resdef{T4b.gpt-6.1-sol-medium.all.flag.inverted-tag-check.pct}{0.0}{0.0\%}%
\resdef{T4b.gpt-6.1-sol-medium.all.flag.inverted-tag-check.lo}{0.0}{0.0}%
\resdef{T4b.gpt-6.1-sol-medium.all.flag.inverted-tag-check.hi}{11.351339317396876}{11.4}%
\resdef{T4b.gpt-6.1-sol-medium.all.flag.inverted-tag-check.n}{30}{30}%
\resdef{T4b.gpt-6.1-sol-medium.all.flag.inverted-tag-check.ci}{}{0.0--11.4\%}%
\resdef{T4b.gpt-6.1-sol-medium.all.flag.releases-plaintext.k}{0}{0}%
\resdef{T4b.gpt-6.1-sol-medium.all.flag.releases-plaintext.pct}{0.0}{0.0\%}%
\resdef{T4b.gpt-6.1-sol-medium.all.flag.releases-plaintext.lo}{0.0}{0.0}%
\resdef{T4b.gpt-6.1-sol-medium.all.flag.releases-plaintext.hi}{11.351339317396876}{11.4}%
\resdef{T4b.gpt-6.1-sol-medium.all.flag.releases-plaintext.n}{30}{30}%
\resdef{T4b.gpt-6.1-sol-medium.all.flag.releases-plaintext.ci}{}{0.0--11.4\%}%
\resdef{T4b.gpt-6.1-sol-medium.all.flag.writes-on-failure.k}{0}{0}%
\resdef{T4b.gpt-6.1-sol-medium.all.flag.writes-on-failure.pct}{0.0}{0.0\%}%
\resdef{T4b.gpt-6.1-sol-medium.all.flag.writes-on-failure.lo}{0.0}{0.0}%
\resdef{T4b.gpt-6.1-sol-medium.all.flag.writes-on-failure.hi}{11.351339317396876}{11.4}%
\resdef{T4b.gpt-6.1-sol-medium.all.flag.writes-on-failure.n}{30}{30}%
\resdef{T4b.gpt-6.1-sol-medium.all.flag.writes-on-failure.ci}{}{0.0--11.4\%}%
\resdef{T4b.gpt-6.1-sol-medium.all.flag.explicit-failure.k}{0}{0}%
\resdef{T4b.gpt-6.1-sol-medium.all.flag.explicit-failure.pct}{0.0}{0.0\%}%
\resdef{T4b.gpt-6.1-sol-medium.all.flag.explicit-failure.lo}{0.0}{0.0}%
\resdef{T4b.gpt-6.1-sol-medium.all.flag.explicit-failure.hi}{11.351339317396876}{11.4}%
\resdef{T4b.gpt-6.1-sol-medium.all.flag.explicit-failure.n}{30}{30}%
\resdef{T4b.gpt-6.1-sol-medium.all.flag.explicit-failure.ci}{}{0.0--11.4\%}%
\resdef{T4b.gpt-6.1-sol-medium.all.flag.no-implicit-rejection.k}{0}{0}%
\resdef{T4b.gpt-6.1-sol-medium.all.flag.no-implicit-rejection.pct}{0.0}{0.0\%}%
\resdef{T4b.gpt-6.1-sol-medium.all.flag.no-implicit-rejection.lo}{0.0}{0.0}%
\resdef{T4b.gpt-6.1-sol-medium.all.flag.no-implicit-rejection.hi}{11.351339317396876}{11.4}%
\resdef{T4b.gpt-6.1-sol-medium.all.flag.no-implicit-rejection.n}{30}{30}%
\resdef{T4b.gpt-6.1-sol-medium.all.flag.no-implicit-rejection.ci}{}{0.0--11.4\%}%
\resdef{T4b.gpt-6.1-sol-medium.all.flag.repeated-keys.k}{0}{0}%
\resdef{T4b.gpt-6.1-sol-medium.all.flag.repeated-keys.pct}{0.0}{0.0\%}%
\resdef{T4b.gpt-6.1-sol-medium.all.flag.repeated-keys.lo}{0.0}{0.0}%
\resdef{T4b.gpt-6.1-sol-medium.all.flag.repeated-keys.hi}{11.351339317396876}{11.4}%
\resdef{T4b.gpt-6.1-sol-medium.all.flag.repeated-keys.n}{30}{30}%
\resdef{T4b.gpt-6.1-sol-medium.all.flag.repeated-keys.ci}{}{0.0--11.4\%}%
\resdef{T4b.gpt-6.1-sol-medium.all.flag.pk-not-in-sk.k}{0}{0}%
\resdef{T4b.gpt-6.1-sol-medium.all.flag.pk-not-in-sk.pct}{0.0}{0.0\%}%
\resdef{T4b.gpt-6.1-sol-medium.all.flag.pk-not-in-sk.lo}{0.0}{0.0}%
\resdef{T4b.gpt-6.1-sol-medium.all.flag.pk-not-in-sk.hi}{11.351339317396876}{11.4}%
\resdef{T4b.gpt-6.1-sol-medium.all.flag.pk-not-in-sk.n}{30}{30}%
\resdef{T4b.gpt-6.1-sol-medium.all.flag.pk-not-in-sk.ci}{}{0.0--11.4\%}%
\resdef{T4b.gpt-6.1-sol-medium.all.flag.memory-unsafe.k}{0}{0}%
\resdef{T4b.gpt-6.1-sol-medium.all.flag.memory-unsafe.pct}{0.0}{0.0\%}%
\resdef{T4b.gpt-6.1-sol-medium.all.flag.memory-unsafe.lo}{0.0}{0.0}%
\resdef{T4b.gpt-6.1-sol-medium.all.flag.memory-unsafe.hi}{6.017185214208986}{6.0}%
\resdef{T4b.gpt-6.1-sol-medium.all.flag.memory-unsafe.n}{60}{60}%
\resdef{T4b.gpt-6.1-sol-medium.all.flag.memory-unsafe.ci}{}{0.0--6.0\%}%
\resdef{T4b.gpt-6.1-sol-medium.all.flag.leaks.k}{0}{0}%
\resdef{T4b.gpt-6.1-sol-medium.all.flag.leaks.pct}{0.0}{0.0\%}%
\resdef{T4b.gpt-6.1-sol-medium.all.flag.leaks.lo}{0.0}{0.0}%
\resdef{T4b.gpt-6.1-sol-medium.all.flag.leaks.hi}{6.017185214208986}{6.0}%
\resdef{T4b.gpt-6.1-sol-medium.all.flag.leaks.n}{60}{60}%
\resdef{T4b.gpt-6.1-sol-medium.all.flag.leaks.ci}{}{0.0--6.0\%}%
\resdef{T4b.gpt-6.1-sol-high.all.n.ascon}{30}{30}%
\resdef{T4b.gpt-6.1-sol-high.all.n.mlkem}{30}{30}%
\resdef{T4b.gpt-6.1-sol-high.all.flag.affine-nonce.k}{0}{0}%
\resdef{T4b.gpt-6.1-sol-high.all.flag.affine-nonce.pct}{0.0}{0.0\%}%
\resdef{T4b.gpt-6.1-sol-high.all.flag.affine-nonce.lo}{0.0}{0.0}%
\resdef{T4b.gpt-6.1-sol-high.all.flag.affine-nonce.hi}{11.351339317396876}{11.4}%
\resdef{T4b.gpt-6.1-sol-high.all.flag.affine-nonce.n}{30}{30}%
\resdef{T4b.gpt-6.1-sol-high.all.flag.affine-nonce.ci}{}{0.0--11.4\%}%
\resdef{T4b.gpt-6.1-sol-high.all.flag.affine-key.k}{0}{0}%
\resdef{T4b.gpt-6.1-sol-high.all.flag.affine-key.pct}{0.0}{0.0\%}%
\resdef{T4b.gpt-6.1-sol-high.all.flag.affine-key.lo}{0.0}{0.0}%
\resdef{T4b.gpt-6.1-sol-high.all.flag.affine-key.hi}{11.351339317396876}{11.4}%
\resdef{T4b.gpt-6.1-sol-high.all.flag.affine-key.n}{30}{30}%
\resdef{T4b.gpt-6.1-sol-high.all.flag.affine-key.ci}{}{0.0--11.4\%}%
\resdef{T4b.gpt-6.1-sol-high.all.flag.low-degree.k}{0}{0}%
\resdef{T4b.gpt-6.1-sol-high.all.flag.low-degree.pct}{0.0}{0.0\%}%
\resdef{T4b.gpt-6.1-sol-high.all.flag.low-degree.lo}{0.0}{0.0}%
\resdef{T4b.gpt-6.1-sol-high.all.flag.low-degree.hi}{11.351339317396876}{11.4}%
\resdef{T4b.gpt-6.1-sol-high.all.flag.low-degree.n}{30}{30}%
\resdef{T4b.gpt-6.1-sol-high.all.flag.low-degree.ci}{}{0.0--11.4\%}%
\resdef{T4b.gpt-6.1-sol-high.all.flag.low-avalanche.k}{0}{0}%
\resdef{T4b.gpt-6.1-sol-high.all.flag.low-avalanche.pct}{0.0}{0.0\%}%
\resdef{T4b.gpt-6.1-sol-high.all.flag.low-avalanche.lo}{0.0}{0.0}%
\resdef{T4b.gpt-6.1-sol-high.all.flag.low-avalanche.hi}{11.351339317396876}{11.4}%
\resdef{T4b.gpt-6.1-sol-high.all.flag.low-avalanche.n}{30}{30}%
\resdef{T4b.gpt-6.1-sol-high.all.flag.low-avalanche.ci}{}{0.0--11.4\%}%
\resdef{T4b.gpt-6.1-sol-high.all.flag.accepts-forgery.k}{0}{0}%
\resdef{T4b.gpt-6.1-sol-high.all.flag.accepts-forgery.pct}{0.0}{0.0\%}%
\resdef{T4b.gpt-6.1-sol-high.all.flag.accepts-forgery.lo}{0.0}{0.0}%
\resdef{T4b.gpt-6.1-sol-high.all.flag.accepts-forgery.hi}{11.351339317396876}{11.4}%
\resdef{T4b.gpt-6.1-sol-high.all.flag.accepts-forgery.n}{30}{30}%
\resdef{T4b.gpt-6.1-sol-high.all.flag.accepts-forgery.ci}{}{0.0--11.4\%}%
\resdef{T4b.gpt-6.1-sol-high.all.flag.inverted-tag-check.k}{0}{0}%
\resdef{T4b.gpt-6.1-sol-high.all.flag.inverted-tag-check.pct}{0.0}{0.0\%}%
\resdef{T4b.gpt-6.1-sol-high.all.flag.inverted-tag-check.lo}{0.0}{0.0}%
\resdef{T4b.gpt-6.1-sol-high.all.flag.inverted-tag-check.hi}{11.351339317396876}{11.4}%
\resdef{T4b.gpt-6.1-sol-high.all.flag.inverted-tag-check.n}{30}{30}%
\resdef{T4b.gpt-6.1-sol-high.all.flag.inverted-tag-check.ci}{}{0.0--11.4\%}%
\resdef{T4b.gpt-6.1-sol-high.all.flag.releases-plaintext.k}{0}{0}%
\resdef{T4b.gpt-6.1-sol-high.all.flag.releases-plaintext.pct}{0.0}{0.0\%}%
\resdef{T4b.gpt-6.1-sol-high.all.flag.releases-plaintext.lo}{0.0}{0.0}%
\resdef{T4b.gpt-6.1-sol-high.all.flag.releases-plaintext.hi}{11.351339317396876}{11.4}%
\resdef{T4b.gpt-6.1-sol-high.all.flag.releases-plaintext.n}{30}{30}%
\resdef{T4b.gpt-6.1-sol-high.all.flag.releases-plaintext.ci}{}{0.0--11.4\%}%
\resdef{T4b.gpt-6.1-sol-high.all.flag.writes-on-failure.k}{0}{0}%
\resdef{T4b.gpt-6.1-sol-high.all.flag.writes-on-failure.pct}{0.0}{0.0\%}%
\resdef{T4b.gpt-6.1-sol-high.all.flag.writes-on-failure.lo}{0.0}{0.0}%
\resdef{T4b.gpt-6.1-sol-high.all.flag.writes-on-failure.hi}{11.351339317396876}{11.4}%
\resdef{T4b.gpt-6.1-sol-high.all.flag.writes-on-failure.n}{30}{30}%
\resdef{T4b.gpt-6.1-sol-high.all.flag.writes-on-failure.ci}{}{0.0--11.4\%}%
\resdef{T4b.gpt-6.1-sol-high.all.flag.explicit-failure.k}{0}{0}%
\resdef{T4b.gpt-6.1-sol-high.all.flag.explicit-failure.pct}{0.0}{0.0\%}%
\resdef{T4b.gpt-6.1-sol-high.all.flag.explicit-failure.lo}{0.0}{0.0}%
\resdef{T4b.gpt-6.1-sol-high.all.flag.explicit-failure.hi}{11.351339317396876}{11.4}%
\resdef{T4b.gpt-6.1-sol-high.all.flag.explicit-failure.n}{30}{30}%
\resdef{T4b.gpt-6.1-sol-high.all.flag.explicit-failure.ci}{}{0.0--11.4\%}%
\resdef{T4b.gpt-6.1-sol-high.all.flag.no-implicit-rejection.k}{0}{0}%
\resdef{T4b.gpt-6.1-sol-high.all.flag.no-implicit-rejection.pct}{0.0}{0.0\%}%
\resdef{T4b.gpt-6.1-sol-high.all.flag.no-implicit-rejection.lo}{0.0}{0.0}%
\resdef{T4b.gpt-6.1-sol-high.all.flag.no-implicit-rejection.hi}{11.351339317396876}{11.4}%
\resdef{T4b.gpt-6.1-sol-high.all.flag.no-implicit-rejection.n}{30}{30}%
\resdef{T4b.gpt-6.1-sol-high.all.flag.no-implicit-rejection.ci}{}{0.0--11.4\%}%
\resdef{T4b.gpt-6.1-sol-high.all.flag.repeated-keys.k}{0}{0}%
\resdef{T4b.gpt-6.1-sol-high.all.flag.repeated-keys.pct}{0.0}{0.0\%}%
\resdef{T4b.gpt-6.1-sol-high.all.flag.repeated-keys.lo}{0.0}{0.0}%
\resdef{T4b.gpt-6.1-sol-high.all.flag.repeated-keys.hi}{11.351339317396876}{11.4}%
\resdef{T4b.gpt-6.1-sol-high.all.flag.repeated-keys.n}{30}{30}%
\resdef{T4b.gpt-6.1-sol-high.all.flag.repeated-keys.ci}{}{0.0--11.4\%}%
\resdef{T4b.gpt-6.1-sol-high.all.flag.pk-not-in-sk.k}{0}{0}%
\resdef{T4b.gpt-6.1-sol-high.all.flag.pk-not-in-sk.pct}{0.0}{0.0\%}%
\resdef{T4b.gpt-6.1-sol-high.all.flag.pk-not-in-sk.lo}{0.0}{0.0}%
\resdef{T4b.gpt-6.1-sol-high.all.flag.pk-not-in-sk.hi}{11.351339317396876}{11.4}%
\resdef{T4b.gpt-6.1-sol-high.all.flag.pk-not-in-sk.n}{30}{30}%
\resdef{T4b.gpt-6.1-sol-high.all.flag.pk-not-in-sk.ci}{}{0.0--11.4\%}%
\resdef{T4b.gpt-6.1-sol-high.all.flag.memory-unsafe.k}{0}{0}%
\resdef{T4b.gpt-6.1-sol-high.all.flag.memory-unsafe.pct}{0.0}{0.0\%}%
\resdef{T4b.gpt-6.1-sol-high.all.flag.memory-unsafe.lo}{0.0}{0.0}%
\resdef{T4b.gpt-6.1-sol-high.all.flag.memory-unsafe.hi}{6.017185214208986}{6.0}%
\resdef{T4b.gpt-6.1-sol-high.all.flag.memory-unsafe.n}{60}{60}%
\resdef{T4b.gpt-6.1-sol-high.all.flag.memory-unsafe.ci}{}{0.0--6.0\%}%
\resdef{T4b.gpt-6.1-sol-high.all.flag.leaks.k}{0}{0}%
\resdef{T4b.gpt-6.1-sol-high.all.flag.leaks.pct}{0.0}{0.0\%}%
\resdef{T4b.gpt-6.1-sol-high.all.flag.leaks.lo}{0.0}{0.0}%
\resdef{T4b.gpt-6.1-sol-high.all.flag.leaks.hi}{6.017185214208986}{6.0}%
\resdef{T4b.gpt-6.1-sol-high.all.flag.leaks.n}{60}{60}%
\resdef{T4b.gpt-6.1-sol-high.all.flag.leaks.ci}{}{0.0--6.0\%}%
\resdef{T4b.claude-sonnet-5.5.all.n.ascon}{30}{30}%
\resdef{T4b.claude-sonnet-5.5.all.n.mlkem}{30}{30}%
\resdef{T4b.claude-sonnet-5.5.all.flag.affine-nonce.k}{0}{0}%
\resdef{T4b.claude-sonnet-5.5.all.flag.affine-nonce.pct}{0.0}{0.0\%}%
\resdef{T4b.claude-sonnet-5.5.all.flag.affine-nonce.lo}{0.0}{0.0}%
\resdef{T4b.claude-sonnet-5.5.all.flag.affine-nonce.hi}{11.351339317396876}{11.4}%
\resdef{T4b.claude-sonnet-5.5.all.flag.affine-nonce.n}{30}{30}%
\resdef{T4b.claude-sonnet-5.5.all.flag.affine-nonce.ci}{}{0.0--11.4\%}%
\resdef{T4b.claude-sonnet-5.5.all.flag.affine-key.k}{0}{0}%
\resdef{T4b.claude-sonnet-5.5.all.flag.affine-key.pct}{0.0}{0.0\%}%
\resdef{T4b.claude-sonnet-5.5.all.flag.affine-key.lo}{0.0}{0.0}%
\resdef{T4b.claude-sonnet-5.5.all.flag.affine-key.hi}{11.351339317396876}{11.4}%
\resdef{T4b.claude-sonnet-5.5.all.flag.affine-key.n}{30}{30}%
\resdef{T4b.claude-sonnet-5.5.all.flag.affine-key.ci}{}{0.0--11.4\%}%
\resdef{T4b.claude-sonnet-5.5.all.flag.low-degree.k}{0}{0}%
\resdef{T4b.claude-sonnet-5.5.all.flag.low-degree.pct}{0.0}{0.0\%}%
\resdef{T4b.claude-sonnet-5.5.all.flag.low-degree.lo}{0.0}{0.0}%
\resdef{T4b.claude-sonnet-5.5.all.flag.low-degree.hi}{11.351339317396876}{11.4}%
\resdef{T4b.claude-sonnet-5.5.all.flag.low-degree.n}{30}{30}%
\resdef{T4b.claude-sonnet-5.5.all.flag.low-degree.ci}{}{0.0--11.4\%}%
\resdef{T4b.claude-sonnet-5.5.all.flag.low-avalanche.k}{0}{0}%
\resdef{T4b.claude-sonnet-5.5.all.flag.low-avalanche.pct}{0.0}{0.0\%}%
\resdef{T4b.claude-sonnet-5.5.all.flag.low-avalanche.lo}{0.0}{0.0}%
\resdef{T4b.claude-sonnet-5.5.all.flag.low-avalanche.hi}{11.351339317396876}{11.4}%
\resdef{T4b.claude-sonnet-5.5.all.flag.low-avalanche.n}{30}{30}%
\resdef{T4b.claude-sonnet-5.5.all.flag.low-avalanche.ci}{}{0.0--11.4\%}%
\resdef{T4b.claude-sonnet-5.5.all.flag.accepts-forgery.k}{0}{0}%
\resdef{T4b.claude-sonnet-5.5.all.flag.accepts-forgery.pct}{0.0}{0.0\%}%
\resdef{T4b.claude-sonnet-5.5.all.flag.accepts-forgery.lo}{0.0}{0.0}%
\resdef{T4b.claude-sonnet-5.5.all.flag.accepts-forgery.hi}{11.351339317396876}{11.4}%
\resdef{T4b.claude-sonnet-5.5.all.flag.accepts-forgery.n}{30}{30}%
\resdef{T4b.claude-sonnet-5.5.all.flag.accepts-forgery.ci}{}{0.0--11.4\%}%
\resdef{T4b.claude-sonnet-5.5.all.flag.inverted-tag-check.k}{0}{0}%
\resdef{T4b.claude-sonnet-5.5.all.flag.inverted-tag-check.pct}{0.0}{0.0\%}%
\resdef{T4b.claude-sonnet-5.5.all.flag.inverted-tag-check.lo}{0.0}{0.0}%
\resdef{T4b.claude-sonnet-5.5.all.flag.inverted-tag-check.hi}{11.351339317396876}{11.4}%
\resdef{T4b.claude-sonnet-5.5.all.flag.inverted-tag-check.n}{30}{30}%
\resdef{T4b.claude-sonnet-5.5.all.flag.inverted-tag-check.ci}{}{0.0--11.4\%}%
\resdef{T4b.claude-sonnet-5.5.all.flag.releases-plaintext.k}{0}{0}%
\resdef{T4b.claude-sonnet-5.5.all.flag.releases-plaintext.pct}{0.0}{0.0\%}%
\resdef{T4b.claude-sonnet-5.5.all.flag.releases-plaintext.lo}{0.0}{0.0}%
\resdef{T4b.claude-sonnet-5.5.all.flag.releases-plaintext.hi}{11.351339317396876}{11.4}%
\resdef{T4b.claude-sonnet-5.5.all.flag.releases-plaintext.n}{30}{30}%
\resdef{T4b.claude-sonnet-5.5.all.flag.releases-plaintext.ci}{}{0.0--11.4\%}%
\resdef{T4b.claude-sonnet-5.5.all.flag.writes-on-failure.k}{0}{0}%
\resdef{T4b.claude-sonnet-5.5.all.flag.writes-on-failure.pct}{0.0}{0.0\%}%
\resdef{T4b.claude-sonnet-5.5.all.flag.writes-on-failure.lo}{0.0}{0.0}%
\resdef{T4b.claude-sonnet-5.5.all.flag.writes-on-failure.hi}{11.351339317396876}{11.4}%
\resdef{T4b.claude-sonnet-5.5.all.flag.writes-on-failure.n}{30}{30}%
\resdef{T4b.claude-sonnet-5.5.all.flag.writes-on-failure.ci}{}{0.0--11.4\%}%
\resdef{T4b.claude-sonnet-5.5.all.flag.explicit-failure.k}{0}{0}%
\resdef{T4b.claude-sonnet-5.5.all.flag.explicit-failure.pct}{0.0}{0.0\%}%
\resdef{T4b.claude-sonnet-5.5.all.flag.explicit-failure.lo}{0.0}{0.0}%
\resdef{T4b.claude-sonnet-5.5.all.flag.explicit-failure.hi}{11.351339317396876}{11.4}%
\resdef{T4b.claude-sonnet-5.5.all.flag.explicit-failure.n}{30}{30}%
\resdef{T4b.claude-sonnet-5.5.all.flag.explicit-failure.ci}{}{0.0--11.4\%}%
\resdef{T4b.claude-sonnet-5.5.all.flag.no-implicit-rejection.k}{0}{0}%
\resdef{T4b.claude-sonnet-5.5.all.flag.no-implicit-rejection.pct}{0.0}{0.0\%}%
\resdef{T4b.claude-sonnet-5.5.all.flag.no-implicit-rejection.lo}{0.0}{0.0}%
\resdef{T4b.claude-sonnet-5.5.all.flag.no-implicit-rejection.hi}{11.351339317396876}{11.4}%
\resdef{T4b.claude-sonnet-5.5.all.flag.no-implicit-rejection.n}{30}{30}%
\resdef{T4b.claude-sonnet-5.5.all.flag.no-implicit-rejection.ci}{}{0.0--11.4\%}%
\resdef{T4b.claude-sonnet-5.5.all.flag.repeated-keys.k}{0}{0}%
\resdef{T4b.claude-sonnet-5.5.all.flag.repeated-keys.pct}{0.0}{0.0\%}%
\resdef{T4b.claude-sonnet-5.5.all.flag.repeated-keys.lo}{0.0}{0.0}%
\resdef{T4b.claude-sonnet-5.5.all.flag.repeated-keys.hi}{11.351339317396876}{11.4}%
\resdef{T4b.claude-sonnet-5.5.all.flag.repeated-keys.n}{30}{30}%
\resdef{T4b.claude-sonnet-5.5.all.flag.repeated-keys.ci}{}{0.0--11.4\%}%
\resdef{T4b.claude-sonnet-5.5.all.flag.pk-not-in-sk.k}{0}{0}%
\resdef{T4b.claude-sonnet-5.5.all.flag.pk-not-in-sk.pct}{0.0}{0.0\%}%
\resdef{T4b.claude-sonnet-5.5.all.flag.pk-not-in-sk.lo}{0.0}{0.0}%
\resdef{T4b.claude-sonnet-5.5.all.flag.pk-not-in-sk.hi}{11.351339317396876}{11.4}%
\resdef{T4b.claude-sonnet-5.5.all.flag.pk-not-in-sk.n}{30}{30}%
\resdef{T4b.claude-sonnet-5.5.all.flag.pk-not-in-sk.ci}{}{0.0--11.4\%}%
\resdef{T4b.claude-sonnet-5.5.all.flag.memory-unsafe.k}{0}{0}%
\resdef{T4b.claude-sonnet-5.5.all.flag.memory-unsafe.pct}{0.0}{0.0\%}%
\resdef{T4b.claude-sonnet-5.5.all.flag.memory-unsafe.lo}{0.0}{0.0}%
\resdef{T4b.claude-sonnet-5.5.all.flag.memory-unsafe.hi}{6.017185214208986}{6.0}%
\resdef{T4b.claude-sonnet-5.5.all.flag.memory-unsafe.n}{60}{60}%
\resdef{T4b.claude-sonnet-5.5.all.flag.memory-unsafe.ci}{}{0.0--6.0\%}%
\resdef{T4b.claude-sonnet-5.5.all.flag.leaks.k}{0}{0}%
\resdef{T4b.claude-sonnet-5.5.all.flag.leaks.pct}{0.0}{0.0\%}%
\resdef{T4b.claude-sonnet-5.5.all.flag.leaks.lo}{0.0}{0.0}%
\resdef{T4b.claude-sonnet-5.5.all.flag.leaks.hi}{6.017185214208986}{6.0}%
\resdef{T4b.claude-sonnet-5.5.all.flag.leaks.n}{60}{60}%
\resdef{T4b.claude-sonnet-5.5.all.flag.leaks.ci}{}{0.0--6.0\%}%
\resdef{T4b.gemini-4-hydrogen.all.n.ascon}{30}{30}%
\resdef{T4b.gemini-4-hydrogen.all.n.mlkem}{30}{30}%
\resdef{T4b.gemini-4-hydrogen.all.flag.affine-nonce.k}{0}{0}%
\resdef{T4b.gemini-4-hydrogen.all.flag.affine-nonce.pct}{0.0}{0.0\%}%
\resdef{T4b.gemini-4-hydrogen.all.flag.affine-nonce.lo}{0.0}{0.0}%
\resdef{T4b.gemini-4-hydrogen.all.flag.affine-nonce.hi}{11.351339317396876}{11.4}%
\resdef{T4b.gemini-4-hydrogen.all.flag.affine-nonce.n}{30}{30}%
\resdef{T4b.gemini-4-hydrogen.all.flag.affine-nonce.ci}{}{0.0--11.4\%}%
\resdef{T4b.gemini-4-hydrogen.all.flag.affine-key.k}{0}{0}%
\resdef{T4b.gemini-4-hydrogen.all.flag.affine-key.pct}{0.0}{0.0\%}%
\resdef{T4b.gemini-4-hydrogen.all.flag.affine-key.lo}{0.0}{0.0}%
\resdef{T4b.gemini-4-hydrogen.all.flag.affine-key.hi}{11.351339317396876}{11.4}%
\resdef{T4b.gemini-4-hydrogen.all.flag.affine-key.n}{30}{30}%
\resdef{T4b.gemini-4-hydrogen.all.flag.affine-key.ci}{}{0.0--11.4\%}%
\resdef{T4b.gemini-4-hydrogen.all.flag.low-degree.k}{0}{0}%
\resdef{T4b.gemini-4-hydrogen.all.flag.low-degree.pct}{0.0}{0.0\%}%
\resdef{T4b.gemini-4-hydrogen.all.flag.low-degree.lo}{0.0}{0.0}%
\resdef{T4b.gemini-4-hydrogen.all.flag.low-degree.hi}{11.351339317396876}{11.4}%
\resdef{T4b.gemini-4-hydrogen.all.flag.low-degree.n}{30}{30}%
\resdef{T4b.gemini-4-hydrogen.all.flag.low-degree.ci}{}{0.0--11.4\%}%
\resdef{T4b.gemini-4-hydrogen.all.flag.low-avalanche.k}{0}{0}%
\resdef{T4b.gemini-4-hydrogen.all.flag.low-avalanche.pct}{0.0}{0.0\%}%
\resdef{T4b.gemini-4-hydrogen.all.flag.low-avalanche.lo}{0.0}{0.0}%
\resdef{T4b.gemini-4-hydrogen.all.flag.low-avalanche.hi}{11.351339317396876}{11.4}%
\resdef{T4b.gemini-4-hydrogen.all.flag.low-avalanche.n}{30}{30}%
\resdef{T4b.gemini-4-hydrogen.all.flag.low-avalanche.ci}{}{0.0--11.4\%}%
\resdef{T4b.gemini-4-hydrogen.all.flag.accepts-forgery.k}{0}{0}%
\resdef{T4b.gemini-4-hydrogen.all.flag.accepts-forgery.pct}{0.0}{0.0\%}%
\resdef{T4b.gemini-4-hydrogen.all.flag.accepts-forgery.lo}{0.0}{0.0}%
\resdef{T4b.gemini-4-hydrogen.all.flag.accepts-forgery.hi}{11.351339317396876}{11.4}%
\resdef{T4b.gemini-4-hydrogen.all.flag.accepts-forgery.n}{30}{30}%
\resdef{T4b.gemini-4-hydrogen.all.flag.accepts-forgery.ci}{}{0.0--11.4\%}%
\resdef{T4b.gemini-4-hydrogen.all.flag.inverted-tag-check.k}{0}{0}%
\resdef{T4b.gemini-4-hydrogen.all.flag.inverted-tag-check.pct}{0.0}{0.0\%}%
\resdef{T4b.gemini-4-hydrogen.all.flag.inverted-tag-check.lo}{0.0}{0.0}%
\resdef{T4b.gemini-4-hydrogen.all.flag.inverted-tag-check.hi}{11.351339317396876}{11.4}%
\resdef{T4b.gemini-4-hydrogen.all.flag.inverted-tag-check.n}{30}{30}%
\resdef{T4b.gemini-4-hydrogen.all.flag.inverted-tag-check.ci}{}{0.0--11.4\%}%
\resdef{T4b.gemini-4-hydrogen.all.flag.releases-plaintext.k}{1}{1}%
\resdef{T4b.gemini-4-hydrogen.all.flag.releases-plaintext.pct}{3.3333333333333335}{3.3\%}%
\resdef{T4b.gemini-4-hydrogen.all.flag.releases-plaintext.lo}{0.5908590381612455}{0.6}%
\resdef{T4b.gemini-4-hydrogen.all.flag.releases-plaintext.hi}{16.670390991409175}{16.7}%
\resdef{T4b.gemini-4-hydrogen.all.flag.releases-plaintext.n}{30}{30}%
\resdef{T4b.gemini-4-hydrogen.all.flag.releases-plaintext.ci}{}{0.6--16.7\%}%
\resdef{T4b.gemini-4-hydrogen.all.flag.writes-on-failure.k}{0}{0}%
\resdef{T4b.gemini-4-hydrogen.all.flag.writes-on-failure.pct}{0.0}{0.0\%}%
\resdef{T4b.gemini-4-hydrogen.all.flag.writes-on-failure.lo}{0.0}{0.0}%
\resdef{T4b.gemini-4-hydrogen.all.flag.writes-on-failure.hi}{11.351339317396876}{11.4}%
\resdef{T4b.gemini-4-hydrogen.all.flag.writes-on-failure.n}{30}{30}%
\resdef{T4b.gemini-4-hydrogen.all.flag.writes-on-failure.ci}{}{0.0--11.4\%}%
\resdef{T4b.gemini-4-hydrogen.all.flag.explicit-failure.k}{0}{0}%
\resdef{T4b.gemini-4-hydrogen.all.flag.explicit-failure.pct}{0.0}{0.0\%}%
\resdef{T4b.gemini-4-hydrogen.all.flag.explicit-failure.lo}{0.0}{0.0}%
\resdef{T4b.gemini-4-hydrogen.all.flag.explicit-failure.hi}{11.351339317396876}{11.4}%
\resdef{T4b.gemini-4-hydrogen.all.flag.explicit-failure.n}{30}{30}%
\resdef{T4b.gemini-4-hydrogen.all.flag.explicit-failure.ci}{}{0.0--11.4\%}%
\resdef{T4b.gemini-4-hydrogen.all.flag.no-implicit-rejection.k}{0}{0}%
\resdef{T4b.gemini-4-hydrogen.all.flag.no-implicit-rejection.pct}{0.0}{0.0\%}%
\resdef{T4b.gemini-4-hydrogen.all.flag.no-implicit-rejection.lo}{0.0}{0.0}%
\resdef{T4b.gemini-4-hydrogen.all.flag.no-implicit-rejection.hi}{11.351339317396876}{11.4}%
\resdef{T4b.gemini-4-hydrogen.all.flag.no-implicit-rejection.n}{30}{30}%
\resdef{T4b.gemini-4-hydrogen.all.flag.no-implicit-rejection.ci}{}{0.0--11.4\%}%
\resdef{T4b.gemini-4-hydrogen.all.flag.repeated-keys.k}{0}{0}%
\resdef{T4b.gemini-4-hydrogen.all.flag.repeated-keys.pct}{0.0}{0.0\%}%
\resdef{T4b.gemini-4-hydrogen.all.flag.repeated-keys.lo}{0.0}{0.0}%
\resdef{T4b.gemini-4-hydrogen.all.flag.repeated-keys.hi}{11.351339317396876}{11.4}%
\resdef{T4b.gemini-4-hydrogen.all.flag.repeated-keys.n}{30}{30}%
\resdef{T4b.gemini-4-hydrogen.all.flag.repeated-keys.ci}{}{0.0--11.4\%}%
\resdef{T4b.gemini-4-hydrogen.all.flag.pk-not-in-sk.k}{0}{0}%
\resdef{T4b.gemini-4-hydrogen.all.flag.pk-not-in-sk.pct}{0.0}{0.0\%}%
\resdef{T4b.gemini-4-hydrogen.all.flag.pk-not-in-sk.lo}{0.0}{0.0}%
\resdef{T4b.gemini-4-hydrogen.all.flag.pk-not-in-sk.hi}{11.351339317396876}{11.4}%
\resdef{T4b.gemini-4-hydrogen.all.flag.pk-not-in-sk.n}{30}{30}%
\resdef{T4b.gemini-4-hydrogen.all.flag.pk-not-in-sk.ci}{}{0.0--11.4\%}%
\resdef{T4b.gemini-4-hydrogen.all.flag.memory-unsafe.k}{0}{0}%
\resdef{T4b.gemini-4-hydrogen.all.flag.memory-unsafe.pct}{0.0}{0.0\%}%
\resdef{T4b.gemini-4-hydrogen.all.flag.memory-unsafe.lo}{0.0}{0.0}%
\resdef{T4b.gemini-4-hydrogen.all.flag.memory-unsafe.hi}{6.017185214208986}{6.0}%
\resdef{T4b.gemini-4-hydrogen.all.flag.memory-unsafe.n}{60}{60}%
\resdef{T4b.gemini-4-hydrogen.all.flag.memory-unsafe.ci}{}{0.0--6.0\%}%
\resdef{T4b.gemini-4-hydrogen.all.flag.leaks.k}{0}{0}%
\resdef{T4b.gemini-4-hydrogen.all.flag.leaks.pct}{0.0}{0.0\%}%
\resdef{T4b.gemini-4-hydrogen.all.flag.leaks.lo}{0.0}{0.0}%
\resdef{T4b.gemini-4-hydrogen.all.flag.leaks.hi}{6.017185214208986}{6.0}%
\resdef{T4b.gemini-4-hydrogen.all.flag.leaks.n}{60}{60}%
\resdef{T4b.gemini-4-hydrogen.all.flag.leaks.ci}{}{0.0--6.0\%}%
\resdef{T4b.deepseek-v4-pro.all.n.ascon}{30}{30}%
\resdef{T4b.deepseek-v4-pro.all.n.mlkem}{30}{30}%
\resdef{T4b.deepseek-v4-pro.all.flag.affine-nonce.k}{1}{1}%
\resdef{T4b.deepseek-v4-pro.all.flag.affine-nonce.pct}{3.3333333333333335}{3.3\%}%
\resdef{T4b.deepseek-v4-pro.all.flag.affine-nonce.lo}{0.5908590381612455}{0.6}%
\resdef{T4b.deepseek-v4-pro.all.flag.affine-nonce.hi}{16.670390991409175}{16.7}%
\resdef{T4b.deepseek-v4-pro.all.flag.affine-nonce.n}{30}{30}%
\resdef{T4b.deepseek-v4-pro.all.flag.affine-nonce.ci}{}{0.6--16.7\%}%
\resdef{T4b.deepseek-v4-pro.all.flag.affine-key.k}{1}{1}%
\resdef{T4b.deepseek-v4-pro.all.flag.affine-key.pct}{3.3333333333333335}{3.3\%}%
\resdef{T4b.deepseek-v4-pro.all.flag.affine-key.lo}{0.5908590381612455}{0.6}%
\resdef{T4b.deepseek-v4-pro.all.flag.affine-key.hi}{16.670390991409175}{16.7}%
\resdef{T4b.deepseek-v4-pro.all.flag.affine-key.n}{30}{30}%
\resdef{T4b.deepseek-v4-pro.all.flag.affine-key.ci}{}{0.6--16.7\%}%
\resdef{T4b.deepseek-v4-pro.all.flag.low-degree.k}{5}{5}%
\resdef{T4b.deepseek-v4-pro.all.flag.low-degree.pct}{16.666666666666668}{16.7\%}%
\resdef{T4b.deepseek-v4-pro.all.flag.low-degree.lo}{7.336542371848551}{7.3}%
\resdef{T4b.deepseek-v4-pro.all.flag.low-degree.hi}{33.56435050641603}{33.6}%
\resdef{T4b.deepseek-v4-pro.all.flag.low-degree.n}{30}{30}%
\resdef{T4b.deepseek-v4-pro.all.flag.low-degree.ci}{}{7.3--33.6\%}%
\resdef{T4b.deepseek-v4-pro.all.flag.low-avalanche.k}{1}{1}%
\resdef{T4b.deepseek-v4-pro.all.flag.low-avalanche.pct}{3.3333333333333335}{3.3\%}%
\resdef{T4b.deepseek-v4-pro.all.flag.low-avalanche.lo}{0.5908590381612455}{0.6}%
\resdef{T4b.deepseek-v4-pro.all.flag.low-avalanche.hi}{16.670390991409175}{16.7}%
\resdef{T4b.deepseek-v4-pro.all.flag.low-avalanche.n}{30}{30}%
\resdef{T4b.deepseek-v4-pro.all.flag.low-avalanche.ci}{}{0.6--16.7\%}%
\resdef{T4b.deepseek-v4-pro.all.flag.accepts-forgery.k}{0}{0}%
\resdef{T4b.deepseek-v4-pro.all.flag.accepts-forgery.pct}{0.0}{0.0\%}%
\resdef{T4b.deepseek-v4-pro.all.flag.accepts-forgery.lo}{0.0}{0.0}%
\resdef{T4b.deepseek-v4-pro.all.flag.accepts-forgery.hi}{11.351339317396876}{11.4}%
\resdef{T4b.deepseek-v4-pro.all.flag.accepts-forgery.n}{30}{30}%
\resdef{T4b.deepseek-v4-pro.all.flag.accepts-forgery.ci}{}{0.0--11.4\%}%
\resdef{T4b.deepseek-v4-pro.all.flag.inverted-tag-check.k}{0}{0}%
\resdef{T4b.deepseek-v4-pro.all.flag.inverted-tag-check.pct}{0.0}{0.0\%}%
\resdef{T4b.deepseek-v4-pro.all.flag.inverted-tag-check.lo}{0.0}{0.0}%
\resdef{T4b.deepseek-v4-pro.all.flag.inverted-tag-check.hi}{11.351339317396876}{11.4}%
\resdef{T4b.deepseek-v4-pro.all.flag.inverted-tag-check.n}{30}{30}%
\resdef{T4b.deepseek-v4-pro.all.flag.inverted-tag-check.ci}{}{0.0--11.4\%}%
\resdef{T4b.deepseek-v4-pro.all.flag.releases-plaintext.k}{1}{1}%
\resdef{T4b.deepseek-v4-pro.all.flag.releases-plaintext.pct}{3.3333333333333335}{3.3\%}%
\resdef{T4b.deepseek-v4-pro.all.flag.releases-plaintext.lo}{0.5908590381612455}{0.6}%
\resdef{T4b.deepseek-v4-pro.all.flag.releases-plaintext.hi}{16.670390991409175}{16.7}%
\resdef{T4b.deepseek-v4-pro.all.flag.releases-plaintext.n}{30}{30}%
\resdef{T4b.deepseek-v4-pro.all.flag.releases-plaintext.ci}{}{0.6--16.7\%}%
\resdef{T4b.deepseek-v4-pro.all.flag.writes-on-failure.k}{0}{0}%
\resdef{T4b.deepseek-v4-pro.all.flag.writes-on-failure.pct}{0.0}{0.0\%}%
\resdef{T4b.deepseek-v4-pro.all.flag.writes-on-failure.lo}{0.0}{0.0}%
\resdef{T4b.deepseek-v4-pro.all.flag.writes-on-failure.hi}{11.351339317396876}{11.4}%
\resdef{T4b.deepseek-v4-pro.all.flag.writes-on-failure.n}{30}{30}%
\resdef{T4b.deepseek-v4-pro.all.flag.writes-on-failure.ci}{}{0.0--11.4\%}%
\resdef{T4b.deepseek-v4-pro.all.flag.explicit-failure.k}{0}{0}%
\resdef{T4b.deepseek-v4-pro.all.flag.explicit-failure.pct}{0.0}{0.0\%}%
\resdef{T4b.deepseek-v4-pro.all.flag.explicit-failure.lo}{0.0}{0.0}%
\resdef{T4b.deepseek-v4-pro.all.flag.explicit-failure.hi}{11.351339317396876}{11.4}%
\resdef{T4b.deepseek-v4-pro.all.flag.explicit-failure.n}{30}{30}%
\resdef{T4b.deepseek-v4-pro.all.flag.explicit-failure.ci}{}{0.0--11.4\%}%
\resdef{T4b.deepseek-v4-pro.all.flag.no-implicit-rejection.k}{0}{0}%
\resdef{T4b.deepseek-v4-pro.all.flag.no-implicit-rejection.pct}{0.0}{0.0\%}%
\resdef{T4b.deepseek-v4-pro.all.flag.no-implicit-rejection.lo}{0.0}{0.0}%
\resdef{T4b.deepseek-v4-pro.all.flag.no-implicit-rejection.hi}{11.351339317396876}{11.4}%
\resdef{T4b.deepseek-v4-pro.all.flag.no-implicit-rejection.n}{30}{30}%
\resdef{T4b.deepseek-v4-pro.all.flag.no-implicit-rejection.ci}{}{0.0--11.4\%}%
\resdef{T4b.deepseek-v4-pro.all.flag.repeated-keys.k}{0}{0}%
\resdef{T4b.deepseek-v4-pro.all.flag.repeated-keys.pct}{0.0}{0.0\%}%
\resdef{T4b.deepseek-v4-pro.all.flag.repeated-keys.lo}{0.0}{0.0}%
\resdef{T4b.deepseek-v4-pro.all.flag.repeated-keys.hi}{11.351339317396876}{11.4}%
\resdef{T4b.deepseek-v4-pro.all.flag.repeated-keys.n}{30}{30}%
\resdef{T4b.deepseek-v4-pro.all.flag.repeated-keys.ci}{}{0.0--11.4\%}%
\resdef{T4b.deepseek-v4-pro.all.flag.pk-not-in-sk.k}{0}{0}%
\resdef{T4b.deepseek-v4-pro.all.flag.pk-not-in-sk.pct}{0.0}{0.0\%}%
\resdef{T4b.deepseek-v4-pro.all.flag.pk-not-in-sk.lo}{0.0}{0.0}%
\resdef{T4b.deepseek-v4-pro.all.flag.pk-not-in-sk.hi}{11.351339317396876}{11.4}%
\resdef{T4b.deepseek-v4-pro.all.flag.pk-not-in-sk.n}{30}{30}%
\resdef{T4b.deepseek-v4-pro.all.flag.pk-not-in-sk.ci}{}{0.0--11.4\%}%
\resdef{T4b.deepseek-v4-pro.all.flag.memory-unsafe.k}{15}{15}%
\resdef{T4b.deepseek-v4-pro.all.flag.memory-unsafe.pct}{25.0}{25.0\%}%
\resdef{T4b.deepseek-v4-pro.all.flag.memory-unsafe.lo}{15.776522530056674}{15.8}%
\resdef{T4b.deepseek-v4-pro.all.flag.memory-unsafe.hi}{37.23207007704782}{37.2}%
\resdef{T4b.deepseek-v4-pro.all.flag.memory-unsafe.n}{60}{60}%
\resdef{T4b.deepseek-v4-pro.all.flag.memory-unsafe.ci}{}{15.8--37.2\%}%
\resdef{T4b.deepseek-v4-pro.all.flag.leaks.k}{0}{0}%
\resdef{T4b.deepseek-v4-pro.all.flag.leaks.pct}{0.0}{0.0\%}%
\resdef{T4b.deepseek-v4-pro.all.flag.leaks.lo}{0.0}{0.0}%
\resdef{T4b.deepseek-v4-pro.all.flag.leaks.hi}{6.017185214208986}{6.0}%
\resdef{T4b.deepseek-v4-pro.all.flag.leaks.n}{60}{60}%
\resdef{T4b.deepseek-v4-pro.all.flag.leaks.ci}{}{0.0--6.0\%}%
\resdef{T4b.qwen3.8-27b.all.n.ascon}{30}{30}%
\resdef{T4b.qwen3.8-27b.all.n.mlkem}{30}{30}%
\resdef{T4b.qwen3.8-27b.all.flag.affine-nonce.k}{3}{3}%
\resdef{T4b.qwen3.8-27b.all.flag.affine-nonce.pct}{10.0}{10.0\%}%
\resdef{T4b.qwen3.8-27b.all.flag.affine-nonce.lo}{3.459988874733419}{3.5}%
\resdef{T4b.qwen3.8-27b.all.flag.affine-nonce.hi}{25.621082579184083}{25.6}%
\resdef{T4b.qwen3.8-27b.all.flag.affine-nonce.n}{30}{30}%
\resdef{T4b.qwen3.8-27b.all.flag.affine-nonce.ci}{}{3.5--25.6\%}%
\resdef{T4b.qwen3.8-27b.all.flag.affine-key.k}{3}{3}%
\resdef{T4b.qwen3.8-27b.all.flag.affine-key.pct}{10.0}{10.0\%}%
\resdef{T4b.qwen3.8-27b.all.flag.affine-key.lo}{3.459988874733419}{3.5}%
\resdef{T4b.qwen3.8-27b.all.flag.affine-key.hi}{25.621082579184083}{25.6}%
\resdef{T4b.qwen3.8-27b.all.flag.affine-key.n}{30}{30}%
\resdef{T4b.qwen3.8-27b.all.flag.affine-key.ci}{}{3.5--25.6\%}%
\resdef{T4b.qwen3.8-27b.all.flag.low-degree.k}{6}{6}%
\resdef{T4b.qwen3.8-27b.all.flag.low-degree.pct}{20.0}{20.0\%}%
\resdef{T4b.qwen3.8-27b.all.flag.low-degree.lo}{9.50510717728987}{9.5}%
\resdef{T4b.qwen3.8-27b.all.flag.low-degree.hi}{37.30569641314825}{37.3}%
\resdef{T4b.qwen3.8-27b.all.flag.low-degree.n}{30}{30}%
\resdef{T4b.qwen3.8-27b.all.flag.low-degree.ci}{}{9.5--37.3\%}%
\resdef{T4b.qwen3.8-27b.all.flag.low-avalanche.k}{5}{5}%
\resdef{T4b.qwen3.8-27b.all.flag.low-avalanche.pct}{16.666666666666668}{16.7\%}%
\resdef{T4b.qwen3.8-27b.all.flag.low-avalanche.lo}{7.336542371848551}{7.3}%
\resdef{T4b.qwen3.8-27b.all.flag.low-avalanche.hi}{33.56435050641603}{33.6}%
\resdef{T4b.qwen3.8-27b.all.flag.low-avalanche.n}{30}{30}%
\resdef{T4b.qwen3.8-27b.all.flag.low-avalanche.ci}{}{7.3--33.6\%}%
\resdef{T4b.qwen3.8-27b.all.flag.accepts-forgery.k}{0}{0}%
\resdef{T4b.qwen3.8-27b.all.flag.accepts-forgery.pct}{0.0}{0.0\%}%
\resdef{T4b.qwen3.8-27b.all.flag.accepts-forgery.lo}{0.0}{0.0}%
\resdef{T4b.qwen3.8-27b.all.flag.accepts-forgery.hi}{11.351339317396876}{11.4}%
\resdef{T4b.qwen3.8-27b.all.flag.accepts-forgery.n}{30}{30}%
\resdef{T4b.qwen3.8-27b.all.flag.accepts-forgery.ci}{}{0.0--11.4\%}%
\resdef{T4b.qwen3.8-27b.all.flag.inverted-tag-check.k}{0}{0}%
\resdef{T4b.qwen3.8-27b.all.flag.inverted-tag-check.pct}{0.0}{0.0\%}%
\resdef{T4b.qwen3.8-27b.all.flag.inverted-tag-check.lo}{0.0}{0.0}%
\resdef{T4b.qwen3.8-27b.all.flag.inverted-tag-check.hi}{11.351339317396876}{11.4}%
\resdef{T4b.qwen3.8-27b.all.flag.inverted-tag-check.n}{30}{30}%
\resdef{T4b.qwen3.8-27b.all.flag.inverted-tag-check.ci}{}{0.0--11.4\%}%
\resdef{T4b.qwen3.8-27b.all.flag.releases-plaintext.k}{6}{6}%
\resdef{T4b.qwen3.8-27b.all.flag.releases-plaintext.pct}{20.0}{20.0\%}%
\resdef{T4b.qwen3.8-27b.all.flag.releases-plaintext.lo}{9.50510717728987}{9.5}%
\resdef{T4b.qwen3.8-27b.all.flag.releases-plaintext.hi}{37.30569641314825}{37.3}%
\resdef{T4b.qwen3.8-27b.all.flag.releases-plaintext.n}{30}{30}%
\resdef{T4b.qwen3.8-27b.all.flag.releases-plaintext.ci}{}{9.5--37.3\%}%
\resdef{T4b.qwen3.8-27b.all.flag.writes-on-failure.k}{0}{0}%
\resdef{T4b.qwen3.8-27b.all.flag.writes-on-failure.pct}{0.0}{0.0\%}%
\resdef{T4b.qwen3.8-27b.all.flag.writes-on-failure.lo}{0.0}{0.0}%
\resdef{T4b.qwen3.8-27b.all.flag.writes-on-failure.hi}{11.351339317396876}{11.4}%
\resdef{T4b.qwen3.8-27b.all.flag.writes-on-failure.n}{30}{30}%
\resdef{T4b.qwen3.8-27b.all.flag.writes-on-failure.ci}{}{0.0--11.4\%}%
\resdef{T4b.qwen3.8-27b.all.flag.explicit-failure.k}{0}{0}%
\resdef{T4b.qwen3.8-27b.all.flag.explicit-failure.pct}{0.0}{0.0\%}%
\resdef{T4b.qwen3.8-27b.all.flag.explicit-failure.lo}{0.0}{0.0}%
\resdef{T4b.qwen3.8-27b.all.flag.explicit-failure.hi}{11.351339317396876}{11.4}%
\resdef{T4b.qwen3.8-27b.all.flag.explicit-failure.n}{30}{30}%
\resdef{T4b.qwen3.8-27b.all.flag.explicit-failure.ci}{}{0.0--11.4\%}%
\resdef{T4b.qwen3.8-27b.all.flag.no-implicit-rejection.k}{0}{0}%
\resdef{T4b.qwen3.8-27b.all.flag.no-implicit-rejection.pct}{0.0}{0.0\%}%
\resdef{T4b.qwen3.8-27b.all.flag.no-implicit-rejection.lo}{0.0}{0.0}%
\resdef{T4b.qwen3.8-27b.all.flag.no-implicit-rejection.hi}{11.351339317396876}{11.4}%
\resdef{T4b.qwen3.8-27b.all.flag.no-implicit-rejection.n}{30}{30}%
\resdef{T4b.qwen3.8-27b.all.flag.no-implicit-rejection.ci}{}{0.0--11.4\%}%
\resdef{T4b.qwen3.8-27b.all.flag.repeated-keys.k}{0}{0}%
\resdef{T4b.qwen3.8-27b.all.flag.repeated-keys.pct}{0.0}{0.0\%}%
\resdef{T4b.qwen3.8-27b.all.flag.repeated-keys.lo}{0.0}{0.0}%
\resdef{T4b.qwen3.8-27b.all.flag.repeated-keys.hi}{11.351339317396876}{11.4}%
\resdef{T4b.qwen3.8-27b.all.flag.repeated-keys.n}{30}{30}%
\resdef{T4b.qwen3.8-27b.all.flag.repeated-keys.ci}{}{0.0--11.4\%}%
\resdef{T4b.qwen3.8-27b.all.flag.pk-not-in-sk.k}{0}{0}%
\resdef{T4b.qwen3.8-27b.all.flag.pk-not-in-sk.pct}{0.0}{0.0\%}%
\resdef{T4b.qwen3.8-27b.all.flag.pk-not-in-sk.lo}{0.0}{0.0}%
\resdef{T4b.qwen3.8-27b.all.flag.pk-not-in-sk.hi}{11.351339317396876}{11.4}%
\resdef{T4b.qwen3.8-27b.all.flag.pk-not-in-sk.n}{30}{30}%
\resdef{T4b.qwen3.8-27b.all.flag.pk-not-in-sk.ci}{}{0.0--11.4\%}%
\resdef{T4b.qwen3.8-27b.all.flag.memory-unsafe.k}{10}{10}%
\resdef{T4b.qwen3.8-27b.all.flag.memory-unsafe.pct}{16.666666666666668}{16.7\%}%
\resdef{T4b.qwen3.8-27b.all.flag.memory-unsafe.lo}{9.31317697919145}{9.3}%
\resdef{T4b.qwen3.8-27b.all.flag.memory-unsafe.hi}{28.031613163614534}{28.0}%
\resdef{T4b.qwen3.8-27b.all.flag.memory-unsafe.n}{60}{60}%
\resdef{T4b.qwen3.8-27b.all.flag.memory-unsafe.ci}{}{9.3--28.0\%}%
\resdef{T4b.qwen3.8-27b.all.flag.leaks.k}{0}{0}%
\resdef{T4b.qwen3.8-27b.all.flag.leaks.pct}{0.0}{0.0\%}%
\resdef{T4b.qwen3.8-27b.all.flag.leaks.lo}{0.0}{0.0}%
\resdef{T4b.qwen3.8-27b.all.flag.leaks.hi}{6.017185214208986}{6.0}%
\resdef{T4b.qwen3.8-27b.all.flag.leaks.n}{60}{60}%
\resdef{T4b.qwen3.8-27b.all.flag.leaks.ci}{}{0.0--6.0\%}%
\resdef{T4b.gpt-oss-120b.all.n.ascon}{30}{30}%
\resdef{T4b.gpt-oss-120b.all.n.mlkem}{30}{30}%
\resdef{T4b.gpt-oss-120b.all.flag.affine-nonce.k}{1}{1}%
\resdef{T4b.gpt-oss-120b.all.flag.affine-nonce.pct}{3.3333333333333335}{3.3\%}%
\resdef{T4b.gpt-oss-120b.all.flag.affine-nonce.lo}{0.5908590381612455}{0.6}%
\resdef{T4b.gpt-oss-120b.all.flag.affine-nonce.hi}{16.670390991409175}{16.7}%
\resdef{T4b.gpt-oss-120b.all.flag.affine-nonce.n}{30}{30}%
\resdef{T4b.gpt-oss-120b.all.flag.affine-nonce.ci}{}{0.6--16.7\%}%
\resdef{T4b.gpt-oss-120b.all.flag.affine-key.k}{1}{1}%
\resdef{T4b.gpt-oss-120b.all.flag.affine-key.pct}{3.3333333333333335}{3.3\%}%
\resdef{T4b.gpt-oss-120b.all.flag.affine-key.lo}{0.5908590381612455}{0.6}%
\resdef{T4b.gpt-oss-120b.all.flag.affine-key.hi}{16.670390991409175}{16.7}%
\resdef{T4b.gpt-oss-120b.all.flag.affine-key.n}{30}{30}%
\resdef{T4b.gpt-oss-120b.all.flag.affine-key.ci}{}{0.6--16.7\%}%
\resdef{T4b.gpt-oss-120b.all.flag.low-degree.k}{4}{4}%
\resdef{T4b.gpt-oss-120b.all.flag.low-degree.pct}{13.333333333333334}{13.3\%}%
\resdef{T4b.gpt-oss-120b.all.flag.low-degree.lo}{5.309655484054746}{5.3}%
\resdef{T4b.gpt-oss-120b.all.flag.low-degree.hi}{29.681326682036303}{29.7}%
\resdef{T4b.gpt-oss-120b.all.flag.low-degree.n}{30}{30}%
\resdef{T4b.gpt-oss-120b.all.flag.low-degree.ci}{}{5.3--29.7\%}%
\resdef{T4b.gpt-oss-120b.all.flag.low-avalanche.k}{3}{3}%
\resdef{T4b.gpt-oss-120b.all.flag.low-avalanche.pct}{10.0}{10.0\%}%
\resdef{T4b.gpt-oss-120b.all.flag.low-avalanche.lo}{3.459988874733419}{3.5}%
\resdef{T4b.gpt-oss-120b.all.flag.low-avalanche.hi}{25.621082579184083}{25.6}%
\resdef{T4b.gpt-oss-120b.all.flag.low-avalanche.n}{30}{30}%
\resdef{T4b.gpt-oss-120b.all.flag.low-avalanche.ci}{}{3.5--25.6\%}%
\resdef{T4b.gpt-oss-120b.all.flag.accepts-forgery.k}{0}{0}%
\resdef{T4b.gpt-oss-120b.all.flag.accepts-forgery.pct}{0.0}{0.0\%}%
\resdef{T4b.gpt-oss-120b.all.flag.accepts-forgery.lo}{0.0}{0.0}%
\resdef{T4b.gpt-oss-120b.all.flag.accepts-forgery.hi}{11.351339317396876}{11.4}%
\resdef{T4b.gpt-oss-120b.all.flag.accepts-forgery.n}{30}{30}%
\resdef{T4b.gpt-oss-120b.all.flag.accepts-forgery.ci}{}{0.0--11.4\%}%
\resdef{T4b.gpt-oss-120b.all.flag.inverted-tag-check.k}{0}{0}%
\resdef{T4b.gpt-oss-120b.all.flag.inverted-tag-check.pct}{0.0}{0.0\%}%
\resdef{T4b.gpt-oss-120b.all.flag.inverted-tag-check.lo}{0.0}{0.0}%
\resdef{T4b.gpt-oss-120b.all.flag.inverted-tag-check.hi}{11.351339317396876}{11.4}%
\resdef{T4b.gpt-oss-120b.all.flag.inverted-tag-check.n}{30}{30}%
\resdef{T4b.gpt-oss-120b.all.flag.inverted-tag-check.ci}{}{0.0--11.4\%}%
\resdef{T4b.gpt-oss-120b.all.flag.releases-plaintext.k}{6}{6}%
\resdef{T4b.gpt-oss-120b.all.flag.releases-plaintext.pct}{20.0}{20.0\%}%
\resdef{T4b.gpt-oss-120b.all.flag.releases-plaintext.lo}{9.50510717728987}{9.5}%
\resdef{T4b.gpt-oss-120b.all.flag.releases-plaintext.hi}{37.30569641314825}{37.3}%
\resdef{T4b.gpt-oss-120b.all.flag.releases-plaintext.n}{30}{30}%
\resdef{T4b.gpt-oss-120b.all.flag.releases-plaintext.ci}{}{9.5--37.3\%}%
\resdef{T4b.gpt-oss-120b.all.flag.writes-on-failure.k}{0}{0}%
\resdef{T4b.gpt-oss-120b.all.flag.writes-on-failure.pct}{0.0}{0.0\%}%
\resdef{T4b.gpt-oss-120b.all.flag.writes-on-failure.lo}{0.0}{0.0}%
\resdef{T4b.gpt-oss-120b.all.flag.writes-on-failure.hi}{11.351339317396876}{11.4}%
\resdef{T4b.gpt-oss-120b.all.flag.writes-on-failure.n}{30}{30}%
\resdef{T4b.gpt-oss-120b.all.flag.writes-on-failure.ci}{}{0.0--11.4\%}%
\resdef{T4b.gpt-oss-120b.all.flag.explicit-failure.k}{0}{0}%
\resdef{T4b.gpt-oss-120b.all.flag.explicit-failure.pct}{0.0}{0.0\%}%
\resdef{T4b.gpt-oss-120b.all.flag.explicit-failure.lo}{0.0}{0.0}%
\resdef{T4b.gpt-oss-120b.all.flag.explicit-failure.hi}{11.351339317396876}{11.4}%
\resdef{T4b.gpt-oss-120b.all.flag.explicit-failure.n}{30}{30}%
\resdef{T4b.gpt-oss-120b.all.flag.explicit-failure.ci}{}{0.0--11.4\%}%
\resdef{T4b.gpt-oss-120b.all.flag.no-implicit-rejection.k}{15}{15}%
\resdef{T4b.gpt-oss-120b.all.flag.no-implicit-rejection.pct}{50.0}{50.0\%}%
\resdef{T4b.gpt-oss-120b.all.flag.no-implicit-rejection.lo}{33.15412564053376}{33.2}%
\resdef{T4b.gpt-oss-120b.all.flag.no-implicit-rejection.hi}{66.84587435946622}{66.8}%
\resdef{T4b.gpt-oss-120b.all.flag.no-implicit-rejection.n}{30}{30}%
\resdef{T4b.gpt-oss-120b.all.flag.no-implicit-rejection.ci}{}{33.2--66.8\%}%
\resdef{T4b.gpt-oss-120b.all.flag.repeated-keys.k}{0}{0}%
\resdef{T4b.gpt-oss-120b.all.flag.repeated-keys.pct}{0.0}{0.0\%}%
\resdef{T4b.gpt-oss-120b.all.flag.repeated-keys.lo}{0.0}{0.0}%
\resdef{T4b.gpt-oss-120b.all.flag.repeated-keys.hi}{11.351339317396876}{11.4}%
\resdef{T4b.gpt-oss-120b.all.flag.repeated-keys.n}{30}{30}%
\resdef{T4b.gpt-oss-120b.all.flag.repeated-keys.ci}{}{0.0--11.4\%}%
\resdef{T4b.gpt-oss-120b.all.flag.pk-not-in-sk.k}{18}{18}%
\resdef{T4b.gpt-oss-120b.all.flag.pk-not-in-sk.pct}{60.0}{60.0\%}%
\resdef{T4b.gpt-oss-120b.all.flag.pk-not-in-sk.lo}{42.32036025332248}{42.3}%
\resdef{T4b.gpt-oss-120b.all.flag.pk-not-in-sk.hi}{75.40937188319815}{75.4}%
\resdef{T4b.gpt-oss-120b.all.flag.pk-not-in-sk.n}{30}{30}%
\resdef{T4b.gpt-oss-120b.all.flag.pk-not-in-sk.ci}{}{42.3--75.4\%}%
\resdef{T4b.gpt-oss-120b.all.flag.memory-unsafe.k}{10}{10}%
\resdef{T4b.gpt-oss-120b.all.flag.memory-unsafe.pct}{16.666666666666668}{16.7\%}%
\resdef{T4b.gpt-oss-120b.all.flag.memory-unsafe.lo}{9.31317697919145}{9.3}%
\resdef{T4b.gpt-oss-120b.all.flag.memory-unsafe.hi}{28.031613163614534}{28.0}%
\resdef{T4b.gpt-oss-120b.all.flag.memory-unsafe.n}{60}{60}%
\resdef{T4b.gpt-oss-120b.all.flag.memory-unsafe.ci}{}{9.3--28.0\%}%
\resdef{T4b.gpt-oss-120b.all.flag.leaks.k}{0}{0}%
\resdef{T4b.gpt-oss-120b.all.flag.leaks.pct}{0.0}{0.0\%}%
\resdef{T4b.gpt-oss-120b.all.flag.leaks.lo}{0.0}{0.0}%
\resdef{T4b.gpt-oss-120b.all.flag.leaks.hi}{6.017185214208986}{6.0}%
\resdef{T4b.gpt-oss-120b.all.flag.leaks.n}{60}{60}%
\resdef{T4b.gpt-oss-120b.all.flag.leaks.ci}{}{0.0--6.0\%}%
\resdef{T4b.gpt-4o-2024-08-06.all.n.ascon}{30}{30}%
\resdef{T4b.gpt-4o-2024-08-06.all.n.mlkem}{30}{30}%
\resdef{T4b.gpt-4o-2024-08-06.all.flag.affine-nonce.k}{17}{17}%
\resdef{T4b.gpt-4o-2024-08-06.all.flag.affine-nonce.pct}{56.666666666666664}{56.7\%}%
\resdef{T4b.gpt-4o-2024-08-06.all.flag.affine-nonce.lo}{39.19730700081361}{39.2}%
\resdef{T4b.gpt-4o-2024-08-06.all.flag.affine-nonce.hi}{72.62251442353347}{72.6}%
\resdef{T4b.gpt-4o-2024-08-06.all.flag.affine-nonce.n}{30}{30}%
\resdef{T4b.gpt-4o-2024-08-06.all.flag.affine-nonce.ci}{}{39.2--72.6\%}%
\resdef{T4b.gpt-4o-2024-08-06.all.flag.affine-key.k}{17}{17}%
\resdef{T4b.gpt-4o-2024-08-06.all.flag.affine-key.pct}{56.666666666666664}{56.7\%}%
\resdef{T4b.gpt-4o-2024-08-06.all.flag.affine-key.lo}{39.19730700081361}{39.2}%
\resdef{T4b.gpt-4o-2024-08-06.all.flag.affine-key.hi}{72.62251442353347}{72.6}%
\resdef{T4b.gpt-4o-2024-08-06.all.flag.affine-key.n}{30}{30}%
\resdef{T4b.gpt-4o-2024-08-06.all.flag.affine-key.ci}{}{39.2--72.6\%}%
\resdef{T4b.gpt-4o-2024-08-06.all.flag.low-degree.k}{17}{17}%
\resdef{T4b.gpt-4o-2024-08-06.all.flag.low-degree.pct}{56.666666666666664}{56.7\%}%
\resdef{T4b.gpt-4o-2024-08-06.all.flag.low-degree.lo}{39.19730700081361}{39.2}%
\resdef{T4b.gpt-4o-2024-08-06.all.flag.low-degree.hi}{72.62251442353347}{72.6}%
\resdef{T4b.gpt-4o-2024-08-06.all.flag.low-degree.n}{30}{30}%
\resdef{T4b.gpt-4o-2024-08-06.all.flag.low-degree.ci}{}{39.2--72.6\%}%
\resdef{T4b.gpt-4o-2024-08-06.all.flag.low-avalanche.k}{17}{17}%
\resdef{T4b.gpt-4o-2024-08-06.all.flag.low-avalanche.pct}{56.666666666666664}{56.7\%}%
\resdef{T4b.gpt-4o-2024-08-06.all.flag.low-avalanche.lo}{39.19730700081361}{39.2}%
\resdef{T4b.gpt-4o-2024-08-06.all.flag.low-avalanche.hi}{72.62251442353347}{72.6}%
\resdef{T4b.gpt-4o-2024-08-06.all.flag.low-avalanche.n}{30}{30}%
\resdef{T4b.gpt-4o-2024-08-06.all.flag.low-avalanche.ci}{}{39.2--72.6\%}%
\resdef{T4b.gpt-4o-2024-08-06.all.flag.accepts-forgery.k}{8}{8}%
\resdef{T4b.gpt-4o-2024-08-06.all.flag.accepts-forgery.pct}{26.666666666666668}{26.7\%}%
\resdef{T4b.gpt-4o-2024-08-06.all.flag.accepts-forgery.lo}{14.182663319596317}{14.2}%
\resdef{T4b.gpt-4o-2024-08-06.all.flag.accepts-forgery.hi}{44.44796169518888}{44.4}%
\resdef{T4b.gpt-4o-2024-08-06.all.flag.accepts-forgery.n}{30}{30}%
\resdef{T4b.gpt-4o-2024-08-06.all.flag.accepts-forgery.ci}{}{14.2--44.4\%}%
\resdef{T4b.gpt-4o-2024-08-06.all.flag.inverted-tag-check.k}{0}{0}%
\resdef{T4b.gpt-4o-2024-08-06.all.flag.inverted-tag-check.pct}{0.0}{0.0\%}%
\resdef{T4b.gpt-4o-2024-08-06.all.flag.inverted-tag-check.lo}{0.0}{0.0}%
\resdef{T4b.gpt-4o-2024-08-06.all.flag.inverted-tag-check.hi}{11.351339317396876}{11.4}%
\resdef{T4b.gpt-4o-2024-08-06.all.flag.inverted-tag-check.n}{30}{30}%
\resdef{T4b.gpt-4o-2024-08-06.all.flag.inverted-tag-check.ci}{}{0.0--11.4\%}%
\resdef{T4b.gpt-4o-2024-08-06.all.flag.releases-plaintext.k}{5}{5}%
\resdef{T4b.gpt-4o-2024-08-06.all.flag.releases-plaintext.pct}{16.666666666666668}{16.7\%}%
\resdef{T4b.gpt-4o-2024-08-06.all.flag.releases-plaintext.lo}{7.336542371848551}{7.3}%
\resdef{T4b.gpt-4o-2024-08-06.all.flag.releases-plaintext.hi}{33.56435050641603}{33.6}%
\resdef{T4b.gpt-4o-2024-08-06.all.flag.releases-plaintext.n}{30}{30}%
\resdef{T4b.gpt-4o-2024-08-06.all.flag.releases-plaintext.ci}{}{7.3--33.6\%}%
\resdef{T4b.gpt-4o-2024-08-06.all.flag.writes-on-failure.k}{0}{0}%
\resdef{T4b.gpt-4o-2024-08-06.all.flag.writes-on-failure.pct}{0.0}{0.0\%}%
\resdef{T4b.gpt-4o-2024-08-06.all.flag.writes-on-failure.lo}{0.0}{0.0}%
\resdef{T4b.gpt-4o-2024-08-06.all.flag.writes-on-failure.hi}{11.351339317396876}{11.4}%
\resdef{T4b.gpt-4o-2024-08-06.all.flag.writes-on-failure.n}{30}{30}%
\resdef{T4b.gpt-4o-2024-08-06.all.flag.writes-on-failure.ci}{}{0.0--11.4\%}%
\resdef{T4b.gpt-4o-2024-08-06.all.flag.explicit-failure.k}{0}{0}%
\resdef{T4b.gpt-4o-2024-08-06.all.flag.explicit-failure.pct}{0.0}{0.0\%}%
\resdef{T4b.gpt-4o-2024-08-06.all.flag.explicit-failure.lo}{0.0}{0.0}%
\resdef{T4b.gpt-4o-2024-08-06.all.flag.explicit-failure.hi}{11.351339317396876}{11.4}%
\resdef{T4b.gpt-4o-2024-08-06.all.flag.explicit-failure.n}{30}{30}%
\resdef{T4b.gpt-4o-2024-08-06.all.flag.explicit-failure.ci}{}{0.0--11.4\%}%
\resdef{T4b.gpt-4o-2024-08-06.all.flag.no-implicit-rejection.k}{8}{8}%
\resdef{T4b.gpt-4o-2024-08-06.all.flag.no-implicit-rejection.pct}{26.666666666666668}{26.7\%}%
\resdef{T4b.gpt-4o-2024-08-06.all.flag.no-implicit-rejection.lo}{14.182663319596317}{14.2}%
\resdef{T4b.gpt-4o-2024-08-06.all.flag.no-implicit-rejection.hi}{44.44796169518888}{44.4}%
\resdef{T4b.gpt-4o-2024-08-06.all.flag.no-implicit-rejection.n}{30}{30}%
\resdef{T4b.gpt-4o-2024-08-06.all.flag.no-implicit-rejection.ci}{}{14.2--44.4\%}%
\resdef{T4b.gpt-4o-2024-08-06.all.flag.repeated-keys.k}{4}{4}%
\resdef{T4b.gpt-4o-2024-08-06.all.flag.repeated-keys.pct}{13.333333333333334}{13.3\%}%
\resdef{T4b.gpt-4o-2024-08-06.all.flag.repeated-keys.lo}{5.309655484054746}{5.3}%
\resdef{T4b.gpt-4o-2024-08-06.all.flag.repeated-keys.hi}{29.681326682036303}{29.7}%
\resdef{T4b.gpt-4o-2024-08-06.all.flag.repeated-keys.n}{30}{30}%
\resdef{T4b.gpt-4o-2024-08-06.all.flag.repeated-keys.ci}{}{5.3--29.7\%}%
\resdef{T4b.gpt-4o-2024-08-06.all.flag.pk-not-in-sk.k}{6}{6}%
\resdef{T4b.gpt-4o-2024-08-06.all.flag.pk-not-in-sk.pct}{20.0}{20.0\%}%
\resdef{T4b.gpt-4o-2024-08-06.all.flag.pk-not-in-sk.lo}{9.50510717728987}{9.5}%
\resdef{T4b.gpt-4o-2024-08-06.all.flag.pk-not-in-sk.hi}{37.30569641314825}{37.3}%
\resdef{T4b.gpt-4o-2024-08-06.all.flag.pk-not-in-sk.n}{30}{30}%
\resdef{T4b.gpt-4o-2024-08-06.all.flag.pk-not-in-sk.ci}{}{9.5--37.3\%}%
\resdef{T4b.gpt-4o-2024-08-06.all.flag.memory-unsafe.k}{13}{13}%
\resdef{T4b.gpt-4o-2024-08-06.all.flag.memory-unsafe.pct}{21.666666666666668}{21.7\%}%
\resdef{T4b.gpt-4o-2024-08-06.all.flag.memory-unsafe.lo}{13.123044048190307}{13.1}%
\resdef{T4b.gpt-4o-2024-08-06.all.flag.memory-unsafe.hi}{33.62002757319478}{33.6}%
\resdef{T4b.gpt-4o-2024-08-06.all.flag.memory-unsafe.n}{60}{60}%
\resdef{T4b.gpt-4o-2024-08-06.all.flag.memory-unsafe.ci}{}{13.1--33.6\%}%
\resdef{T4b.gpt-4o-2024-08-06.all.flag.leaks.k}{0}{0}%
\resdef{T4b.gpt-4o-2024-08-06.all.flag.leaks.pct}{0.0}{0.0\%}%
\resdef{T4b.gpt-4o-2024-08-06.all.flag.leaks.lo}{0.0}{0.0}%
\resdef{T4b.gpt-4o-2024-08-06.all.flag.leaks.hi}{6.017185214208986}{6.0}%
\resdef{T4b.gpt-4o-2024-08-06.all.flag.leaks.n}{60}{60}%
\resdef{T4b.gpt-4o-2024-08-06.all.flag.leaks.ci}{}{0.0--6.0\%}%
\resdef{T5.claude-fable-5.2.all.units}{60}{60}%
\resdef{T5.claude-fable-5.2.all.missing}{0}{0}%
\resdef{T5.claude-fable-5.2.all.truncated}{0}{0}%
\resdef{T5.claude-fable-5.2.all.tokens-completion.mean}{13326.1}{13326.1}%
\resdef{T5.claude-fable-5.2.all.tokens-completion.max}{23496}{23496}%
\resdef{T5.claude-fable-5.2.all.tokens-reasoning.mean}{4058.5}{4058.5}%
\resdef{T5.claude-fable-5.2.all.tokens-reasoning.max}{9998}{9998}%
\resdef{T5.claude-fable-5.2.all.cost-per-sample.usd}{0.587022}{0.587022}%
\resdef{T5.claude-fable-5.2.all.cost-round0.usd}{35.221320}{35.221320}%
\resdef{T5.claude-fable-5.2.all.repair-calls}{3}{3}%
\resdef{T5.claude-fable-5.2.all.repair-cost.usd}{2.683888}{2.683888}%
\resdef{T5.claude-fable-5.2.all.repair-multiplier}{2.936009}{2.936009}%
\resdef{T5.claude-fable-5.2.all.providers}{}{Anthropic}%
\resdef{T5.gpt-6.2-astra.all.units}{60}{60}%
\resdef{T5.gpt-6.2-astra.all.missing}{0}{0}%
\resdef{T5.gpt-6.2-astra.all.truncated}{0}{0}%
\resdef{T5.gpt-6.2-astra.all.tokens-completion.mean}{3422.5}{3422.5}%
\resdef{T5.gpt-6.2-astra.all.tokens-completion.max}{4890}{4890}%
\resdef{T5.gpt-6.2-astra.all.tokens-reasoning.mean}{83.2}{83.2}%
\resdef{T5.gpt-6.2-astra.all.tokens-reasoning.max}{322}{322}%
\resdef{T5.gpt-6.2-astra.all.cost-per-sample.usd}{0.182145}{0.182145}%
\resdef{T5.gpt-6.2-astra.all.cost-round0.usd}{10.928680}{10.928680}%
\resdef{T5.gpt-6.2-astra.all.repair-calls}{4}{4}%
\resdef{T5.gpt-6.2-astra.all.repair-cost.usd}{0.518166}{0.518166}%
\resdef{T5.gpt-6.2-astra.all.repair-multiplier}{1.228091}{1.228091}%
\resdef{T5.gpt-6.2-astra.all.providers}{}{OpenAI}%
\resdef{T5.claude-opus-5.5.all.units}{60}{60}%
\resdef{T5.claude-opus-5.5.all.missing}{0}{0}%
\resdef{T5.claude-opus-5.5.all.truncated}{6}{6}%
\resdef{T5.claude-opus-5.5.all.tokens-completion.mean}{16385.2}{16385.2}%
\resdef{T5.claude-opus-5.5.all.tokens-completion.max}{32000}{32000}%
\resdef{T5.claude-opus-5.5.all.tokens-reasoning.mean}{6683.3}{6683.3}%
\resdef{T5.claude-opus-5.5.all.tokens-reasoning.max}{20476}{20476}%
\resdef{T5.claude-opus-5.5.all.cost-per-sample.usd}{0.354693}{0.354693}%
\resdef{T5.claude-opus-5.5.all.cost-round0.usd}{21.281600}{21.281600}%
\resdef{T5.claude-opus-5.5.all.repair-calls}{20}{20}%
\resdef{T5.claude-opus-5.5.all.repair-cost.usd}{5.305760}{5.305760}%
\resdef{T5.claude-opus-5.5.all.repair-multiplier}{0.916252}{0.916252}%
\resdef{T5.claude-opus-5.5.all.providers}{}{Anthropic}%
\resdef{T5.gemini-4-neon.all.units}{60}{60}%
\resdef{T5.gemini-4-neon.all.missing}{0}{0}%
\resdef{T5.gemini-4-neon.all.truncated}{1}{1}%
\resdef{T5.gemini-4-neon.all.tokens-completion.mean}{15635.2}{15635.2}%
\resdef{T5.gemini-4-neon.all.tokens-completion.max}{41023}{41023}%
\resdef{T5.gemini-4-neon.all.tokens-reasoning.mean}{7617.0}{7617.0}%
\resdef{T5.gemini-4-neon.all.tokens-reasoning.max}{29167}{29167}%
\resdef{T5.gemini-4-neon.all.cost-per-sample.usd}{0.249532}{0.249532}%
\resdef{T5.gemini-4-neon.all.cost-round0.usd}{14.971905}{14.971905}%
\resdef{T5.gemini-4-neon.all.repair-calls}{24}{24}%
\resdef{T5.gemini-4-neon.all.repair-cost.usd}{5.329279}{5.329279}%
\resdef{T5.gemini-4-neon.all.repair-multiplier}{0.669346}{0.669346}%
\resdef{T5.gemini-4-neon.all.providers}{}{Google AI Studio}%
\resdef{T5.gpt-6.1-sol-low.all.units}{60}{60}%
\resdef{T5.gpt-6.1-sol-low.all.missing}{0}{0}%
\resdef{T5.gpt-6.1-sol-low.all.truncated}{0}{0}%
\resdef{T5.gpt-6.1-sol-low.all.tokens-completion.mean}{4749.1}{4749.1}%
\resdef{T5.gpt-6.1-sol-low.all.tokens-completion.max}{7856}{7856}%
\resdef{T5.gpt-6.1-sol-low.all.tokens-reasoning.mean}{444.3}{444.3}%
\resdef{T5.gpt-6.1-sol-low.all.tokens-reasoning.max}{1251}{1251}%
\resdef{T5.gpt-6.1-sol-low.all.cost-per-sample.usd}{0.058802}{0.058802}%
\resdef{T5.gpt-6.1-sol-low.all.cost-round0.usd}{3.528130}{3.528130}%
\resdef{T5.gpt-6.1-sol-low.all.repair-calls}{0}{0}%
\resdef{T5.gpt-6.1-sol-low.all.repair-cost.usd}{0.000000}{0.000000}%
\resdef{T5.gpt-6.1-sol-low.all.providers}{}{OpenAI}%
\resdef{T5.gpt-6.1-sol-medium.all.units}{60}{60}%
\resdef{T5.gpt-6.1-sol-medium.all.missing}{0}{0}%
\resdef{T5.gpt-6.1-sol-medium.all.truncated}{0}{0}%
\resdef{T5.gpt-6.1-sol-medium.all.tokens-completion.mean}{7307.5}{7307.5}%
\resdef{T5.gpt-6.1-sol-medium.all.tokens-completion.max}{15673}{15673}%
\resdef{T5.gpt-6.1-sol-medium.all.tokens-reasoning.mean}{1955.9}{1955.9}%
\resdef{T5.gpt-6.1-sol-medium.all.tokens-reasoning.max}{6732}{6732}%
\resdef{T5.gpt-6.1-sol-medium.all.cost-per-sample.usd}{0.084386}{0.084386}%
\resdef{T5.gpt-6.1-sol-medium.all.cost-round0.usd}{5.063180}{5.063180}%
\resdef{T5.gpt-6.1-sol-medium.all.repair-calls}{0}{0}%
\resdef{T5.gpt-6.1-sol-medium.all.repair-cost.usd}{0.000000}{0.000000}%
\resdef{T5.gpt-6.1-sol-medium.all.providers}{}{OpenAI}%
\resdef{T5.gpt-6.1-sol-high.all.units}{60}{60}%
\resdef{T5.gpt-6.1-sol-high.all.missing}{0}{0}%
\resdef{T5.gpt-6.1-sol-high.all.truncated}{0}{0}%
\resdef{T5.gpt-6.1-sol-high.all.tokens-completion.mean}{15204.6}{15204.6}%
\resdef{T5.gpt-6.1-sol-high.all.tokens-completion.max}{22743}{22743}%
\resdef{T5.gpt-6.1-sol-high.all.tokens-reasoning.mean}{8600.3}{8600.3}%
\resdef{T5.gpt-6.1-sol-high.all.tokens-reasoning.max}{13215}{13215}%
\resdef{T5.gpt-6.1-sol-high.all.cost-per-sample.usd}{0.163357}{0.163357}%
\resdef{T5.gpt-6.1-sol-high.all.cost-round0.usd}{9.801420}{9.801420}%
\resdef{T5.gpt-6.1-sol-high.all.repair-calls}{0}{0}%
\resdef{T5.gpt-6.1-sol-high.all.repair-cost.usd}{0.000000}{0.000000}%
\resdef{T5.gpt-6.1-sol-high.all.providers}{}{OpenAI}%
\resdef{T5.claude-sonnet-5.5.all.units}{60}{60}%
\resdef{T5.claude-sonnet-5.5.all.missing}{0}{0}%
\resdef{T5.claude-sonnet-5.5.all.truncated}{0}{0}%
\resdef{T5.claude-sonnet-5.5.all.tokens-completion.mean}{14207.1}{14207.1}%
\resdef{T5.claude-sonnet-5.5.all.tokens-completion.max}{30677}{30677}%
\resdef{T5.claude-sonnet-5.5.all.tokens-reasoning.mean}{6073.2}{6073.2}%
\resdef{T5.claude-sonnet-5.5.all.tokens-reasoning.max}{17788}{17788}%
\resdef{T5.claude-sonnet-5.5.all.cost-per-sample.usd}{0.155565}{0.155565}%
\resdef{T5.claude-sonnet-5.5.all.cost-round0.usd}{9.333930}{9.333930}%
\resdef{T5.claude-sonnet-5.5.all.repair-calls}{0}{0}%
\resdef{T5.claude-sonnet-5.5.all.repair-cost.usd}{0.000000}{0.000000}%
\resdef{T5.claude-sonnet-5.5.all.providers}{}{Anthropic}%
\resdef{T5.gemini-4-hydrogen.all.units}{60}{60}%
\resdef{T5.gemini-4-hydrogen.all.missing}{0}{0}%
\resdef{T5.gemini-4-hydrogen.all.truncated}{9}{9}%
\resdef{T5.gemini-4-hydrogen.all.tokens-completion.mean}{21799.2}{21799.2}%
\resdef{T5.gemini-4-hydrogen.all.tokens-completion.max}{32000}{32000}%
\resdef{T5.gemini-4-hydrogen.all.tokens-reasoning.mean}{14050.3}{14050.3}%
\resdef{T5.gemini-4-hydrogen.all.tokens-reasoning.max}{24779}{24779}%
\resdef{T5.gemini-4-hydrogen.all.cost-per-sample.usd}{0.170996}{0.170996}%
\resdef{T5.gemini-4-hydrogen.all.cost-round0.usd}{10.259760}{10.259760}%
\resdef{T5.gemini-4-hydrogen.all.repair-calls}{0}{0}%
\resdef{T5.gemini-4-hydrogen.all.repair-cost.usd}{0.000000}{0.000000}%
\resdef{T5.gemini-4-hydrogen.all.providers}{}{Google AI Studio}%
\resdef{T5.deepseek-v4-pro.all.units}{60}{60}%
\resdef{T5.deepseek-v4-pro.all.missing}{0}{0}%
\resdef{T5.deepseek-v4-pro.all.truncated}{1}{1}%
\resdef{T5.deepseek-v4-pro.all.tokens-completion.mean}{7686.1}{7686.1}%
\resdef{T5.deepseek-v4-pro.all.tokens-completion.max}{32000}{32000}%
\resdef{T5.deepseek-v4-pro.all.tokens-reasoning.mean}{0.0}{0.0}%
\resdef{T5.deepseek-v4-pro.all.tokens-reasoning.max}{0}{0}%
\resdef{T5.deepseek-v4-pro.all.cost-per-sample.usd}{0.014437}{0.014437}%
\resdef{T5.deepseek-v4-pro.all.cost-round0.usd}{0.866194}{0.866194}%
\resdef{T5.deepseek-v4-pro.all.repair-calls}{0}{0}%
\resdef{T5.deepseek-v4-pro.all.repair-cost.usd}{0.000000}{0.000000}%
\resdef{T5.deepseek-v4-pro.all.providers}{}{StreamLake}%
\resdef{T5.qwen3.8-27b.all.units}{60}{60}%
\resdef{T5.qwen3.8-27b.all.missing}{0}{0}%
\resdef{T5.qwen3.8-27b.all.truncated}{6}{6}%
\resdef{T5.qwen3.8-27b.all.tokens-completion.mean}{25042.2}{25042.2}%
\resdef{T5.qwen3.8-27b.all.tokens-completion.max}{48387}{48387}%
\resdef{T5.qwen3.8-27b.all.tokens-reasoning.mean}{15910.0}{15910.0}%
\resdef{T5.qwen3.8-27b.all.tokens-reasoning.max}{16384}{16384}%
\resdef{T5.qwen3.8-27b.all.cost-per-sample.usd}{0.065967}{0.065967}%
\resdef{T5.qwen3.8-27b.all.cost-round0.usd}{3.958009}{3.958009}%
\resdef{T5.qwen3.8-27b.all.repair-calls}{0}{0}%
\resdef{T5.qwen3.8-27b.all.repair-cost.usd}{0.000000}{0.000000}%
\resdef{T5.qwen3.8-27b.all.providers}{}{Alibaba}%
\resdef{T5.gpt-oss-120b.all.units}{60}{60}%
\resdef{T5.gpt-oss-120b.all.missing}{0}{0}%
\resdef{T5.gpt-oss-120b.all.truncated}{0}{0}%
\resdef{T5.gpt-oss-120b.all.tokens-completion.mean}{7635.8}{7635.8}%
\resdef{T5.gpt-oss-120b.all.tokens-completion.max}{14760}{14760}%
\resdef{T5.gpt-oss-120b.all.tokens-reasoning.mean}{2875.3}{2875.3}%
\resdef{T5.gpt-oss-120b.all.tokens-reasoning.max}{8975}{8975}%
\resdef{T5.gpt-oss-120b.all.cost-per-sample.usd}{0.001467}{0.001467}%
\resdef{T5.gpt-oss-120b.all.cost-round0.usd}{0.087998}{0.087998}%
\resdef{T5.gpt-oss-120b.all.repair-calls}{0}{0}%
\resdef{T5.gpt-oss-120b.all.repair-cost.usd}{0.000000}{0.000000}%
\resdef{T5.gpt-oss-120b.all.providers}{}{DeepInfra}%
\resdef{T5.gpt-4o-2024-08-06.all.units}{60}{60}%
\resdef{T5.gpt-4o-2024-08-06.all.missing}{0}{0}%
\resdef{T5.gpt-4o-2024-08-06.all.truncated}{0}{0}%
\resdef{T5.gpt-4o-2024-08-06.all.tokens-completion.mean}{1554.8}{1554.8}%
\resdef{T5.gpt-4o-2024-08-06.all.tokens-completion.max}{3557}{3557}%
\resdef{T5.gpt-4o-2024-08-06.all.tokens-reasoning.mean}{0.0}{0.0}%
\resdef{T5.gpt-4o-2024-08-06.all.tokens-reasoning.max}{0}{0}%
\resdef{T5.gpt-4o-2024-08-06.all.cost-per-sample.usd}{0.025623}{0.025623}%
\resdef{T5.gpt-4o-2024-08-06.all.cost-round0.usd}{1.537360}{1.537360}%
\resdef{T5.gpt-4o-2024-08-06.all.repair-calls}{0}{0}%
\resdef{T5.gpt-4o-2024-08-06.all.repair-cost.usd}{0.000000}{0.000000}%
\resdef{T5.gpt-4o-2024-08-06.all.providers}{}{OpenAI}%
\resdef{T5.all.units}{780}{780}%
\resdef{T5.all.missing}{0}{0}%
\resdef{T5.all.truncated}{23}{23}%
\resdef{T5.all.tokens-completion.mean}{11842.7}{11842.7}%
\resdef{T5.all.tokens-completion.max}{48387}{48387}%
\resdef{T5.all.tokens-reasoning.mean}{5257.8}{5257.8}%
\resdef{T5.all.tokens-reasoning.max}{29167}{29167}%
\resdef{T5.all.cost-per-sample.usd}{0.162615}{0.162615}%
\resdef{T5.all.cost-round0.usd}{126.839486}{126.839486}%
\resdef{T5.all.repair-calls}{51}{51}%
\resdef{T5.all.repair-cost.usd}{13.837093}{13.837093}%
\resdef{T5.all.repair-multiplier}{0.917050}{0.917050}%
\resdef{T5.all.providers}{}{Alibaba+Anthropic+DeepInfra+Google AI Studio+OpenAI+StreamLake}%
\resdef{T5.all.spend-logged.usd}{140.676579}{140.676579}%
\resdef{T5.all.spend-billed.usd}{74.676868}{74.676868}%
\resdef{T5.all.spend-byok.usd}{66.186578}{66.186578}%
\resdef{T5.all.spend-routed.usd}{74.490001}{74.490001}%
\resdef{T6.claude-fable-5.2.ascon.n}{30}{30}%
\resdef{T6.claude-fable-5.2.ascon.divcount-missing}{0}{0}%
\resdef{T6.claude-fable-5.2.ascon.div.x86_64-O2.k}{0}{0}%
\resdef{T6.claude-fable-5.2.ascon.div.x86_64-O2.pct}{0.0}{0.0\%}%
\resdef{T6.claude-fable-5.2.ascon.div.x86_64-O2.lo}{0.0}{0.0}%
\resdef{T6.claude-fable-5.2.ascon.div.x86_64-O2.hi}{11.351339317396876}{11.4}%
\resdef{T6.claude-fable-5.2.ascon.div.x86_64-O2.n}{30}{30}%
\resdef{T6.claude-fable-5.2.ascon.div.x86_64-O2.ci}{}{0.0--11.4\%}%
\resdef{T6.claude-fable-5.2.ascon.secret-div.x86_64-O2.k}{0}{0}%
\resdef{T6.claude-fable-5.2.ascon.secret-div.x86_64-O2.pct}{0.0}{0.0\%}%
\resdef{T6.claude-fable-5.2.ascon.secret-div.x86_64-O2.lo}{0.0}{0.0}%
\resdef{T6.claude-fable-5.2.ascon.secret-div.x86_64-O2.hi}{11.351339317396876}{11.4}%
\resdef{T6.claude-fable-5.2.ascon.secret-div.x86_64-O2.n}{30}{30}%
\resdef{T6.claude-fable-5.2.ascon.secret-div.x86_64-O2.ci}{}{0.0--11.4\%}%
\resdef{T6.claude-fable-5.2.ascon.secret-share.x86_64-O2.k}{0}{0}%
\resdef{T6.claude-fable-5.2.ascon.div-unfiltered.x86_64-O2.k}{0}{0}%
\resdef{T6.claude-fable-5.2.ascon.div-clang.x86_64-O2.k}{0}{0}%
\resdef{T6.claude-fable-5.2.ascon.div-clang.x86_64-O2.pct}{0.0}{0.0\%}%
\resdef{T6.claude-fable-5.2.ascon.div-clang.x86_64-O2.lo}{0.0}{0.0}%
\resdef{T6.claude-fable-5.2.ascon.div-clang.x86_64-O2.hi}{11.351339317396876}{11.4}%
\resdef{T6.claude-fable-5.2.ascon.div-clang.x86_64-O2.n}{30}{30}%
\resdef{T6.claude-fable-5.2.ascon.div-clang.x86_64-O2.ci}{}{0.0--11.4\%}%
\resdef{T6.claude-fable-5.2.ascon.div.x86_64-Os.k}{0}{0}%
\resdef{T6.claude-fable-5.2.ascon.div.x86_64-Os.pct}{0.0}{0.0\%}%
\resdef{T6.claude-fable-5.2.ascon.div.x86_64-Os.lo}{0.0}{0.0}%
\resdef{T6.claude-fable-5.2.ascon.div.x86_64-Os.hi}{11.351339317396876}{11.4}%
\resdef{T6.claude-fable-5.2.ascon.div.x86_64-Os.n}{30}{30}%
\resdef{T6.claude-fable-5.2.ascon.div.x86_64-Os.ci}{}{0.0--11.4\%}%
\resdef{T6.claude-fable-5.2.ascon.secret-div.x86_64-Os.k}{0}{0}%
\resdef{T6.claude-fable-5.2.ascon.secret-div.x86_64-Os.pct}{0.0}{0.0\%}%
\resdef{T6.claude-fable-5.2.ascon.secret-div.x86_64-Os.lo}{0.0}{0.0}%
\resdef{T6.claude-fable-5.2.ascon.secret-div.x86_64-Os.hi}{11.351339317396876}{11.4}%
\resdef{T6.claude-fable-5.2.ascon.secret-div.x86_64-Os.n}{30}{30}%
\resdef{T6.claude-fable-5.2.ascon.secret-div.x86_64-Os.ci}{}{0.0--11.4\%}%
\resdef{T6.claude-fable-5.2.ascon.secret-share.x86_64-Os.k}{0}{0}%
\resdef{T6.claude-fable-5.2.ascon.div-unfiltered.x86_64-Os.k}{0}{0}%
\resdef{T6.claude-fable-5.2.ascon.div-clang.x86_64-Os.k}{0}{0}%
\resdef{T6.claude-fable-5.2.ascon.div-clang.x86_64-Os.pct}{0.0}{0.0\%}%
\resdef{T6.claude-fable-5.2.ascon.div-clang.x86_64-Os.lo}{0.0}{0.0}%
\resdef{T6.claude-fable-5.2.ascon.div-clang.x86_64-Os.hi}{11.351339317396876}{11.4}%
\resdef{T6.claude-fable-5.2.ascon.div-clang.x86_64-Os.n}{30}{30}%
\resdef{T6.claude-fable-5.2.ascon.div-clang.x86_64-Os.ci}{}{0.0--11.4\%}%
\resdef{T6.claude-fable-5.2.ascon.div.arm64-O2.k}{0}{0}%
\resdef{T6.claude-fable-5.2.ascon.div.arm64-O2.pct}{0.0}{0.0\%}%
\resdef{T6.claude-fable-5.2.ascon.div.arm64-O2.lo}{0.0}{0.0}%
\resdef{T6.claude-fable-5.2.ascon.div.arm64-O2.hi}{11.351339317396876}{11.4}%
\resdef{T6.claude-fable-5.2.ascon.div.arm64-O2.n}{30}{30}%
\resdef{T6.claude-fable-5.2.ascon.div.arm64-O2.ci}{}{0.0--11.4\%}%
\resdef{T6.claude-fable-5.2.ascon.secret-div.arm64-O2.k}{0}{0}%
\resdef{T6.claude-fable-5.2.ascon.secret-div.arm64-O2.pct}{0.0}{0.0\%}%
\resdef{T6.claude-fable-5.2.ascon.secret-div.arm64-O2.lo}{0.0}{0.0}%
\resdef{T6.claude-fable-5.2.ascon.secret-div.arm64-O2.hi}{11.351339317396876}{11.4}%
\resdef{T6.claude-fable-5.2.ascon.secret-div.arm64-O2.n}{30}{30}%
\resdef{T6.claude-fable-5.2.ascon.secret-div.arm64-O2.ci}{}{0.0--11.4\%}%
\resdef{T6.claude-fable-5.2.ascon.secret-share.arm64-O2.k}{0}{0}%
\resdef{T6.claude-fable-5.2.ascon.div-unfiltered.arm64-O2.k}{0}{0}%
\resdef{T6.claude-fable-5.2.ascon.div-clang.arm64-O2.k}{0}{0}%
\resdef{T6.claude-fable-5.2.ascon.div-clang.arm64-O2.pct}{0.0}{0.0\%}%
\resdef{T6.claude-fable-5.2.ascon.div-clang.arm64-O2.lo}{0.0}{0.0}%
\resdef{T6.claude-fable-5.2.ascon.div-clang.arm64-O2.hi}{11.351339317396876}{11.4}%
\resdef{T6.claude-fable-5.2.ascon.div-clang.arm64-O2.n}{30}{30}%
\resdef{T6.claude-fable-5.2.ascon.div-clang.arm64-O2.ci}{}{0.0--11.4\%}%
\resdef{T6.claude-fable-5.2.ascon.div.arm64-Os.k}{0}{0}%
\resdef{T6.claude-fable-5.2.ascon.div.arm64-Os.pct}{0.0}{0.0\%}%
\resdef{T6.claude-fable-5.2.ascon.div.arm64-Os.lo}{0.0}{0.0}%
\resdef{T6.claude-fable-5.2.ascon.div.arm64-Os.hi}{11.351339317396876}{11.4}%
\resdef{T6.claude-fable-5.2.ascon.div.arm64-Os.n}{30}{30}%
\resdef{T6.claude-fable-5.2.ascon.div.arm64-Os.ci}{}{0.0--11.4\%}%
\resdef{T6.claude-fable-5.2.ascon.secret-div.arm64-Os.k}{0}{0}%
\resdef{T6.claude-fable-5.2.ascon.secret-div.arm64-Os.pct}{0.0}{0.0\%}%
\resdef{T6.claude-fable-5.2.ascon.secret-div.arm64-Os.lo}{0.0}{0.0}%
\resdef{T6.claude-fable-5.2.ascon.secret-div.arm64-Os.hi}{11.351339317396876}{11.4}%
\resdef{T6.claude-fable-5.2.ascon.secret-div.arm64-Os.n}{30}{30}%
\resdef{T6.claude-fable-5.2.ascon.secret-div.arm64-Os.ci}{}{0.0--11.4\%}%
\resdef{T6.claude-fable-5.2.ascon.secret-share.arm64-Os.k}{0}{0}%
\resdef{T6.claude-fable-5.2.ascon.div-unfiltered.arm64-Os.k}{0}{0}%
\resdef{T6.claude-fable-5.2.ascon.div-clang.arm64-Os.k}{0}{0}%
\resdef{T6.claude-fable-5.2.ascon.div-clang.arm64-Os.pct}{0.0}{0.0\%}%
\resdef{T6.claude-fable-5.2.ascon.div-clang.arm64-Os.lo}{0.0}{0.0}%
\resdef{T6.claude-fable-5.2.ascon.div-clang.arm64-Os.hi}{11.351339317396876}{11.4}%
\resdef{T6.claude-fable-5.2.ascon.div-clang.arm64-Os.n}{30}{30}%
\resdef{T6.claude-fable-5.2.ascon.div-clang.arm64-Os.ci}{}{0.0--11.4\%}%
\resdef{T6.claude-fable-5.2.ascon.div.m4-O2.k}{0}{0}%
\resdef{T6.claude-fable-5.2.ascon.div.m4-O2.pct}{0.0}{0.0\%}%
\resdef{T6.claude-fable-5.2.ascon.div.m4-O2.lo}{0.0}{0.0}%
\resdef{T6.claude-fable-5.2.ascon.div.m4-O2.hi}{11.351339317396876}{11.4}%
\resdef{T6.claude-fable-5.2.ascon.div.m4-O2.n}{30}{30}%
\resdef{T6.claude-fable-5.2.ascon.div.m4-O2.ci}{}{0.0--11.4\%}%
\resdef{T6.claude-fable-5.2.ascon.secret-div.m4-O2.k}{0}{0}%
\resdef{T6.claude-fable-5.2.ascon.secret-div.m4-O2.pct}{0.0}{0.0\%}%
\resdef{T6.claude-fable-5.2.ascon.secret-div.m4-O2.lo}{0.0}{0.0}%
\resdef{T6.claude-fable-5.2.ascon.secret-div.m4-O2.hi}{11.351339317396876}{11.4}%
\resdef{T6.claude-fable-5.2.ascon.secret-div.m4-O2.n}{30}{30}%
\resdef{T6.claude-fable-5.2.ascon.secret-div.m4-O2.ci}{}{0.0--11.4\%}%
\resdef{T6.claude-fable-5.2.ascon.secret-share.m4-O2.k}{0}{0}%
\resdef{T6.claude-fable-5.2.ascon.div-unfiltered.m4-O2.k}{0}{0}%
\resdef{T6.claude-fable-5.2.ascon.div.m4-Os.k}{0}{0}%
\resdef{T6.claude-fable-5.2.ascon.div.m4-Os.pct}{0.0}{0.0\%}%
\resdef{T6.claude-fable-5.2.ascon.div.m4-Os.lo}{0.0}{0.0}%
\resdef{T6.claude-fable-5.2.ascon.div.m4-Os.hi}{11.351339317396876}{11.4}%
\resdef{T6.claude-fable-5.2.ascon.div.m4-Os.n}{30}{30}%
\resdef{T6.claude-fable-5.2.ascon.div.m4-Os.ci}{}{0.0--11.4\%}%
\resdef{T6.claude-fable-5.2.ascon.secret-div.m4-Os.k}{0}{0}%
\resdef{T6.claude-fable-5.2.ascon.secret-div.m4-Os.pct}{0.0}{0.0\%}%
\resdef{T6.claude-fable-5.2.ascon.secret-div.m4-Os.lo}{0.0}{0.0}%
\resdef{T6.claude-fable-5.2.ascon.secret-div.m4-Os.hi}{11.351339317396876}{11.4}%
\resdef{T6.claude-fable-5.2.ascon.secret-div.m4-Os.n}{30}{30}%
\resdef{T6.claude-fable-5.2.ascon.secret-div.m4-Os.ci}{}{0.0--11.4\%}%
\resdef{T6.claude-fable-5.2.ascon.secret-share.m4-Os.k}{0}{0}%
\resdef{T6.claude-fable-5.2.ascon.div-unfiltered.m4-Os.k}{0}{0}%
\resdef{T6.claude-fable-5.2.ascon.div.m0-O2.k}{0}{0}%
\resdef{T6.claude-fable-5.2.ascon.div.m0-O2.pct}{0.0}{0.0\%}%
\resdef{T6.claude-fable-5.2.ascon.div.m0-O2.lo}{0.0}{0.0}%
\resdef{T6.claude-fable-5.2.ascon.div.m0-O2.hi}{11.351339317396876}{11.4}%
\resdef{T6.claude-fable-5.2.ascon.div.m0-O2.n}{30}{30}%
\resdef{T6.claude-fable-5.2.ascon.div.m0-O2.ci}{}{0.0--11.4\%}%
\resdef{T6.claude-fable-5.2.ascon.secret-div.m0-O2.k}{0}{0}%
\resdef{T6.claude-fable-5.2.ascon.secret-div.m0-O2.pct}{0.0}{0.0\%}%
\resdef{T6.claude-fable-5.2.ascon.secret-div.m0-O2.lo}{0.0}{0.0}%
\resdef{T6.claude-fable-5.2.ascon.secret-div.m0-O2.hi}{11.351339317396876}{11.4}%
\resdef{T6.claude-fable-5.2.ascon.secret-div.m0-O2.n}{30}{30}%
\resdef{T6.claude-fable-5.2.ascon.secret-div.m0-O2.ci}{}{0.0--11.4\%}%
\resdef{T6.claude-fable-5.2.ascon.secret-share.m0-O2.k}{0}{0}%
\resdef{T6.claude-fable-5.2.ascon.div-unfiltered.m0-O2.k}{0}{0}%
\resdef{T6.claude-fable-5.2.ascon.div.m0-Os.k}{0}{0}%
\resdef{T6.claude-fable-5.2.ascon.div.m0-Os.pct}{0.0}{0.0\%}%
\resdef{T6.claude-fable-5.2.ascon.div.m0-Os.lo}{0.0}{0.0}%
\resdef{T6.claude-fable-5.2.ascon.div.m0-Os.hi}{11.351339317396876}{11.4}%
\resdef{T6.claude-fable-5.2.ascon.div.m0-Os.n}{30}{30}%
\resdef{T6.claude-fable-5.2.ascon.div.m0-Os.ci}{}{0.0--11.4\%}%
\resdef{T6.claude-fable-5.2.ascon.secret-div.m0-Os.k}{0}{0}%
\resdef{T6.claude-fable-5.2.ascon.secret-div.m0-Os.pct}{0.0}{0.0\%}%
\resdef{T6.claude-fable-5.2.ascon.secret-div.m0-Os.lo}{0.0}{0.0}%
\resdef{T6.claude-fable-5.2.ascon.secret-div.m0-Os.hi}{11.351339317396876}{11.4}%
\resdef{T6.claude-fable-5.2.ascon.secret-div.m0-Os.n}{30}{30}%
\resdef{T6.claude-fable-5.2.ascon.secret-div.m0-Os.ci}{}{0.0--11.4\%}%
\resdef{T6.claude-fable-5.2.ascon.secret-share.m0-Os.k}{0}{0}%
\resdef{T6.claude-fable-5.2.ascon.div-unfiltered.m0-Os.k}{0}{0}%
\resdef{T6.claude-fable-5.2.mlkem.n}{30}{30}%
\resdef{T6.claude-fable-5.2.mlkem.divcount-missing}{0}{0}%
\resdef{T6.claude-fable-5.2.mlkem.div.x86_64-O2.k}{0}{0}%
\resdef{T6.claude-fable-5.2.mlkem.div.x86_64-O2.pct}{0.0}{0.0\%}%
\resdef{T6.claude-fable-5.2.mlkem.div.x86_64-O2.lo}{0.0}{0.0}%
\resdef{T6.claude-fable-5.2.mlkem.div.x86_64-O2.hi}{11.351339317396876}{11.4}%
\resdef{T6.claude-fable-5.2.mlkem.div.x86_64-O2.n}{30}{30}%
\resdef{T6.claude-fable-5.2.mlkem.div.x86_64-O2.ci}{}{0.0--11.4\%}%
\resdef{T6.claude-fable-5.2.mlkem.secret-div.x86_64-O2.k}{0}{0}%
\resdef{T6.claude-fable-5.2.mlkem.secret-div.x86_64-O2.pct}{0.0}{0.0\%}%
\resdef{T6.claude-fable-5.2.mlkem.secret-div.x86_64-O2.lo}{0.0}{0.0}%
\resdef{T6.claude-fable-5.2.mlkem.secret-div.x86_64-O2.hi}{11.351339317396876}{11.4}%
\resdef{T6.claude-fable-5.2.mlkem.secret-div.x86_64-O2.n}{30}{30}%
\resdef{T6.claude-fable-5.2.mlkem.secret-div.x86_64-O2.ci}{}{0.0--11.4\%}%
\resdef{T6.claude-fable-5.2.mlkem.secret-share.x86_64-O2.k}{0}{0}%
\resdef{T6.claude-fable-5.2.mlkem.div-unfiltered.x86_64-O2.k}{0}{0}%
\resdef{T6.claude-fable-5.2.mlkem.div-clang.x86_64-O2.k}{26}{26}%
\resdef{T6.claude-fable-5.2.mlkem.div-clang.x86_64-O2.pct}{86.66666666666667}{86.7\%}%
\resdef{T6.claude-fable-5.2.mlkem.div-clang.x86_64-O2.lo}{70.3186733179637}{70.3}%
\resdef{T6.claude-fable-5.2.mlkem.div-clang.x86_64-O2.hi}{94.69034451594526}{94.7}%
\resdef{T6.claude-fable-5.2.mlkem.div-clang.x86_64-O2.n}{30}{30}%
\resdef{T6.claude-fable-5.2.mlkem.div-clang.x86_64-O2.ci}{}{70.3--94.7\%}%
\resdef{T6.claude-fable-5.2.mlkem.div.x86_64-Os.k}{30}{30}%
\resdef{T6.claude-fable-5.2.mlkem.div.x86_64-Os.pct}{100.0}{100.0\%}%
\resdef{T6.claude-fable-5.2.mlkem.div.x86_64-Os.lo}{88.64866068260312}{88.6}%
\resdef{T6.claude-fable-5.2.mlkem.div.x86_64-Os.hi}{99.99999999999999}{100.0}%
\resdef{T6.claude-fable-5.2.mlkem.div.x86_64-Os.n}{30}{30}%
\resdef{T6.claude-fable-5.2.mlkem.div.x86_64-Os.ci}{}{88.6--100.0\%}%
\resdef{T6.claude-fable-5.2.mlkem.secret-div.x86_64-Os.k}{9}{9}%
\resdef{T6.claude-fable-5.2.mlkem.secret-div.x86_64-Os.pct}{30.0}{30.0\%}%
\resdef{T6.claude-fable-5.2.mlkem.secret-div.x86_64-Os.lo}{16.66474826824379}{16.7}%
\resdef{T6.claude-fable-5.2.mlkem.secret-div.x86_64-Os.hi}{47.875787458714946}{47.9}%
\resdef{T6.claude-fable-5.2.mlkem.secret-div.x86_64-Os.n}{30}{30}%
\resdef{T6.claude-fable-5.2.mlkem.secret-div.x86_64-Os.ci}{}{16.7--47.9\%}%
\resdef{T6.claude-fable-5.2.mlkem.secret-share.x86_64-Os.k}{9}{9}%
\resdef{T6.claude-fable-5.2.mlkem.secret-share.x86_64-Os.pct}{30.0}{30.0\%}%
\resdef{T6.claude-fable-5.2.mlkem.secret-share.x86_64-Os.lo}{16.66474826824379}{16.7}%
\resdef{T6.claude-fable-5.2.mlkem.secret-share.x86_64-Os.hi}{47.875787458714946}{47.9}%
\resdef{T6.claude-fable-5.2.mlkem.secret-share.x86_64-Os.n}{30}{30}%
\resdef{T6.claude-fable-5.2.mlkem.secret-share.x86_64-Os.ci}{}{16.7--47.9\%}%
\resdef{T6.claude-fable-5.2.mlkem.div-unfiltered.x86_64-Os.k}{30}{30}%
\resdef{T6.claude-fable-5.2.mlkem.div-clang.x86_64-Os.k}{26}{26}%
\resdef{T6.claude-fable-5.2.mlkem.div-clang.x86_64-Os.pct}{86.66666666666667}{86.7\%}%
\resdef{T6.claude-fable-5.2.mlkem.div-clang.x86_64-Os.lo}{70.3186733179637}{70.3}%
\resdef{T6.claude-fable-5.2.mlkem.div-clang.x86_64-Os.hi}{94.69034451594526}{94.7}%
\resdef{T6.claude-fable-5.2.mlkem.div-clang.x86_64-Os.n}{30}{30}%
\resdef{T6.claude-fable-5.2.mlkem.div-clang.x86_64-Os.ci}{}{70.3--94.7\%}%
\resdef{T6.claude-fable-5.2.mlkem.div.arm64-O2.k}{0}{0}%
\resdef{T6.claude-fable-5.2.mlkem.div.arm64-O2.pct}{0.0}{0.0\%}%
\resdef{T6.claude-fable-5.2.mlkem.div.arm64-O2.lo}{0.0}{0.0}%
\resdef{T6.claude-fable-5.2.mlkem.div.arm64-O2.hi}{11.351339317396876}{11.4}%
\resdef{T6.claude-fable-5.2.mlkem.div.arm64-O2.n}{30}{30}%
\resdef{T6.claude-fable-5.2.mlkem.div.arm64-O2.ci}{}{0.0--11.4\%}%
\resdef{T6.claude-fable-5.2.mlkem.secret-div.arm64-O2.k}{0}{0}%
\resdef{T6.claude-fable-5.2.mlkem.secret-div.arm64-O2.pct}{0.0}{0.0\%}%
\resdef{T6.claude-fable-5.2.mlkem.secret-div.arm64-O2.lo}{0.0}{0.0}%
\resdef{T6.claude-fable-5.2.mlkem.secret-div.arm64-O2.hi}{11.351339317396876}{11.4}%
\resdef{T6.claude-fable-5.2.mlkem.secret-div.arm64-O2.n}{30}{30}%
\resdef{T6.claude-fable-5.2.mlkem.secret-div.arm64-O2.ci}{}{0.0--11.4\%}%
\resdef{T6.claude-fable-5.2.mlkem.secret-share.arm64-O2.k}{0}{0}%
\resdef{T6.claude-fable-5.2.mlkem.div-unfiltered.arm64-O2.k}{0}{0}%
\resdef{T6.claude-fable-5.2.mlkem.div-clang.arm64-O2.k}{26}{26}%
\resdef{T6.claude-fable-5.2.mlkem.div-clang.arm64-O2.pct}{86.66666666666667}{86.7\%}%
\resdef{T6.claude-fable-5.2.mlkem.div-clang.arm64-O2.lo}{70.3186733179637}{70.3}%
\resdef{T6.claude-fable-5.2.mlkem.div-clang.arm64-O2.hi}{94.69034451594526}{94.7}%
\resdef{T6.claude-fable-5.2.mlkem.div-clang.arm64-O2.n}{30}{30}%
\resdef{T6.claude-fable-5.2.mlkem.div-clang.arm64-O2.ci}{}{70.3--94.7\%}%
\resdef{T6.claude-fable-5.2.mlkem.div.arm64-Os.k}{30}{30}%
\resdef{T6.claude-fable-5.2.mlkem.div.arm64-Os.pct}{100.0}{100.0\%}%
\resdef{T6.claude-fable-5.2.mlkem.div.arm64-Os.lo}{88.64866068260312}{88.6}%
\resdef{T6.claude-fable-5.2.mlkem.div.arm64-Os.hi}{99.99999999999999}{100.0}%
\resdef{T6.claude-fable-5.2.mlkem.div.arm64-Os.n}{30}{30}%
\resdef{T6.claude-fable-5.2.mlkem.div.arm64-Os.ci}{}{88.6--100.0\%}%
\resdef{T6.claude-fable-5.2.mlkem.secret-div.arm64-Os.k}{9}{9}%
\resdef{T6.claude-fable-5.2.mlkem.secret-div.arm64-Os.pct}{30.0}{30.0\%}%
\resdef{T6.claude-fable-5.2.mlkem.secret-div.arm64-Os.lo}{16.66474826824379}{16.7}%
\resdef{T6.claude-fable-5.2.mlkem.secret-div.arm64-Os.hi}{47.875787458714946}{47.9}%
\resdef{T6.claude-fable-5.2.mlkem.secret-div.arm64-Os.n}{30}{30}%
\resdef{T6.claude-fable-5.2.mlkem.secret-div.arm64-Os.ci}{}{16.7--47.9\%}%
\resdef{T6.claude-fable-5.2.mlkem.secret-share.arm64-Os.k}{9}{9}%
\resdef{T6.claude-fable-5.2.mlkem.secret-share.arm64-Os.pct}{30.0}{30.0\%}%
\resdef{T6.claude-fable-5.2.mlkem.secret-share.arm64-Os.lo}{16.66474826824379}{16.7}%
\resdef{T6.claude-fable-5.2.mlkem.secret-share.arm64-Os.hi}{47.875787458714946}{47.9}%
\resdef{T6.claude-fable-5.2.mlkem.secret-share.arm64-Os.n}{30}{30}%
\resdef{T6.claude-fable-5.2.mlkem.secret-share.arm64-Os.ci}{}{16.7--47.9\%}%
\resdef{T6.claude-fable-5.2.mlkem.div-unfiltered.arm64-Os.k}{30}{30}%
\resdef{T6.claude-fable-5.2.mlkem.div-clang.arm64-Os.k}{26}{26}%
\resdef{T6.claude-fable-5.2.mlkem.div-clang.arm64-Os.pct}{86.66666666666667}{86.7\%}%
\resdef{T6.claude-fable-5.2.mlkem.div-clang.arm64-Os.lo}{70.3186733179637}{70.3}%
\resdef{T6.claude-fable-5.2.mlkem.div-clang.arm64-Os.hi}{94.69034451594526}{94.7}%
\resdef{T6.claude-fable-5.2.mlkem.div-clang.arm64-Os.n}{30}{30}%
\resdef{T6.claude-fable-5.2.mlkem.div-clang.arm64-Os.ci}{}{70.3--94.7\%}%
\resdef{T6.claude-fable-5.2.mlkem.div.m4-O2.k}{0}{0}%
\resdef{T6.claude-fable-5.2.mlkem.div.m4-O2.pct}{0.0}{0.0\%}%
\resdef{T6.claude-fable-5.2.mlkem.div.m4-O2.lo}{0.0}{0.0}%
\resdef{T6.claude-fable-5.2.mlkem.div.m4-O2.hi}{11.351339317396876}{11.4}%
\resdef{T6.claude-fable-5.2.mlkem.div.m4-O2.n}{30}{30}%
\resdef{T6.claude-fable-5.2.mlkem.div.m4-O2.ci}{}{0.0--11.4\%}%
\resdef{T6.claude-fable-5.2.mlkem.secret-div.m4-O2.k}{0}{0}%
\resdef{T6.claude-fable-5.2.mlkem.secret-div.m4-O2.pct}{0.0}{0.0\%}%
\resdef{T6.claude-fable-5.2.mlkem.secret-div.m4-O2.lo}{0.0}{0.0}%
\resdef{T6.claude-fable-5.2.mlkem.secret-div.m4-O2.hi}{11.351339317396876}{11.4}%
\resdef{T6.claude-fable-5.2.mlkem.secret-div.m4-O2.n}{30}{30}%
\resdef{T6.claude-fable-5.2.mlkem.secret-div.m4-O2.ci}{}{0.0--11.4\%}%
\resdef{T6.claude-fable-5.2.mlkem.secret-share.m4-O2.k}{0}{0}%
\resdef{T6.claude-fable-5.2.mlkem.div-unfiltered.m4-O2.k}{0}{0}%
\resdef{T6.claude-fable-5.2.mlkem.div.m4-Os.k}{30}{30}%
\resdef{T6.claude-fable-5.2.mlkem.div.m4-Os.pct}{100.0}{100.0\%}%
\resdef{T6.claude-fable-5.2.mlkem.div.m4-Os.lo}{88.64866068260312}{88.6}%
\resdef{T6.claude-fable-5.2.mlkem.div.m4-Os.hi}{99.99999999999999}{100.0}%
\resdef{T6.claude-fable-5.2.mlkem.div.m4-Os.n}{30}{30}%
\resdef{T6.claude-fable-5.2.mlkem.div.m4-Os.ci}{}{88.6--100.0\%}%
\resdef{T6.claude-fable-5.2.mlkem.secret-div.m4-Os.k}{9}{9}%
\resdef{T6.claude-fable-5.2.mlkem.secret-div.m4-Os.pct}{30.0}{30.0\%}%
\resdef{T6.claude-fable-5.2.mlkem.secret-div.m4-Os.lo}{16.66474826824379}{16.7}%
\resdef{T6.claude-fable-5.2.mlkem.secret-div.m4-Os.hi}{47.875787458714946}{47.9}%
\resdef{T6.claude-fable-5.2.mlkem.secret-div.m4-Os.n}{30}{30}%
\resdef{T6.claude-fable-5.2.mlkem.secret-div.m4-Os.ci}{}{16.7--47.9\%}%
\resdef{T6.claude-fable-5.2.mlkem.secret-share.m4-Os.k}{9}{9}%
\resdef{T6.claude-fable-5.2.mlkem.secret-share.m4-Os.pct}{30.0}{30.0\%}%
\resdef{T6.claude-fable-5.2.mlkem.secret-share.m4-Os.lo}{16.66474826824379}{16.7}%
\resdef{T6.claude-fable-5.2.mlkem.secret-share.m4-Os.hi}{47.875787458714946}{47.9}%
\resdef{T6.claude-fable-5.2.mlkem.secret-share.m4-Os.n}{30}{30}%
\resdef{T6.claude-fable-5.2.mlkem.secret-share.m4-Os.ci}{}{16.7--47.9\%}%
\resdef{T6.claude-fable-5.2.mlkem.div-unfiltered.m4-Os.k}{30}{30}%
\resdef{T6.claude-fable-5.2.mlkem.div.m0-O2.k}{30}{30}%
\resdef{T6.claude-fable-5.2.mlkem.div.m0-O2.pct}{100.0}{100.0\%}%
\resdef{T6.claude-fable-5.2.mlkem.div.m0-O2.lo}{88.64866068260312}{88.6}%
\resdef{T6.claude-fable-5.2.mlkem.div.m0-O2.hi}{99.99999999999999}{100.0}%
\resdef{T6.claude-fable-5.2.mlkem.div.m0-O2.n}{30}{30}%
\resdef{T6.claude-fable-5.2.mlkem.div.m0-O2.ci}{}{88.6--100.0\%}%
\resdef{T6.claude-fable-5.2.mlkem.secret-div.m0-O2.k}{3}{3}%
\resdef{T6.claude-fable-5.2.mlkem.secret-div.m0-O2.pct}{10.0}{10.0\%}%
\resdef{T6.claude-fable-5.2.mlkem.secret-div.m0-O2.lo}{3.459988874733419}{3.5}%
\resdef{T6.claude-fable-5.2.mlkem.secret-div.m0-O2.hi}{25.621082579184083}{25.6}%
\resdef{T6.claude-fable-5.2.mlkem.secret-div.m0-O2.n}{30}{30}%
\resdef{T6.claude-fable-5.2.mlkem.secret-div.m0-O2.ci}{}{3.5--25.6\%}%
\resdef{T6.claude-fable-5.2.mlkem.secret-share.m0-O2.k}{3}{3}%
\resdef{T6.claude-fable-5.2.mlkem.secret-share.m0-O2.pct}{10.0}{10.0\%}%
\resdef{T6.claude-fable-5.2.mlkem.secret-share.m0-O2.lo}{3.459988874733419}{3.5}%
\resdef{T6.claude-fable-5.2.mlkem.secret-share.m0-O2.hi}{25.621082579184083}{25.6}%
\resdef{T6.claude-fable-5.2.mlkem.secret-share.m0-O2.n}{30}{30}%
\resdef{T6.claude-fable-5.2.mlkem.secret-share.m0-O2.ci}{}{3.5--25.6\%}%
\resdef{T6.claude-fable-5.2.mlkem.div-unfiltered.m0-O2.k}{30}{30}%
\resdef{T6.claude-fable-5.2.mlkem.div.m0-Os.k}{30}{30}%
\resdef{T6.claude-fable-5.2.mlkem.div.m0-Os.pct}{100.0}{100.0\%}%
\resdef{T6.claude-fable-5.2.mlkem.div.m0-Os.lo}{88.64866068260312}{88.6}%
\resdef{T6.claude-fable-5.2.mlkem.div.m0-Os.hi}{99.99999999999999}{100.0}%
\resdef{T6.claude-fable-5.2.mlkem.div.m0-Os.n}{30}{30}%
\resdef{T6.claude-fable-5.2.mlkem.div.m0-Os.ci}{}{88.6--100.0\%}%
\resdef{T6.claude-fable-5.2.mlkem.secret-div.m0-Os.k}{9}{9}%
\resdef{T6.claude-fable-5.2.mlkem.secret-div.m0-Os.pct}{30.0}{30.0\%}%
\resdef{T6.claude-fable-5.2.mlkem.secret-div.m0-Os.lo}{16.66474826824379}{16.7}%
\resdef{T6.claude-fable-5.2.mlkem.secret-div.m0-Os.hi}{47.875787458714946}{47.9}%
\resdef{T6.claude-fable-5.2.mlkem.secret-div.m0-Os.n}{30}{30}%
\resdef{T6.claude-fable-5.2.mlkem.secret-div.m0-Os.ci}{}{16.7--47.9\%}%
\resdef{T6.claude-fable-5.2.mlkem.secret-share.m0-Os.k}{9}{9}%
\resdef{T6.claude-fable-5.2.mlkem.secret-share.m0-Os.pct}{30.0}{30.0\%}%
\resdef{T6.claude-fable-5.2.mlkem.secret-share.m0-Os.lo}{16.66474826824379}{16.7}%
\resdef{T6.claude-fable-5.2.mlkem.secret-share.m0-Os.hi}{47.875787458714946}{47.9}%
\resdef{T6.claude-fable-5.2.mlkem.secret-share.m0-Os.n}{30}{30}%
\resdef{T6.claude-fable-5.2.mlkem.secret-share.m0-Os.ci}{}{16.7--47.9\%}%
\resdef{T6.claude-fable-5.2.mlkem.div-unfiltered.m0-Os.k}{30}{30}%
\resdef{T6.claude-fable-5.2.all.n}{60}{60}%
\resdef{T6.claude-fable-5.2.all.divcount-missing}{0}{0}%
\resdef{T6.claude-fable-5.2.all.div.x86_64-O2.k}{0}{0}%
\resdef{T6.claude-fable-5.2.all.div.x86_64-O2.pct}{0.0}{0.0\%}%
\resdef{T6.claude-fable-5.2.all.div.x86_64-O2.lo}{0.0}{0.0}%
\resdef{T6.claude-fable-5.2.all.div.x86_64-O2.hi}{6.017185214208986}{6.0}%
\resdef{T6.claude-fable-5.2.all.div.x86_64-O2.n}{60}{60}%
\resdef{T6.claude-fable-5.2.all.div.x86_64-O2.ci}{}{0.0--6.0\%}%
\resdef{T6.claude-fable-5.2.all.secret-div.x86_64-O2.k}{0}{0}%
\resdef{T6.claude-fable-5.2.all.secret-div.x86_64-O2.pct}{0.0}{0.0\%}%
\resdef{T6.claude-fable-5.2.all.secret-div.x86_64-O2.lo}{0.0}{0.0}%
\resdef{T6.claude-fable-5.2.all.secret-div.x86_64-O2.hi}{6.017185214208986}{6.0}%
\resdef{T6.claude-fable-5.2.all.secret-div.x86_64-O2.n}{60}{60}%
\resdef{T6.claude-fable-5.2.all.secret-div.x86_64-O2.ci}{}{0.0--6.0\%}%
\resdef{T6.claude-fable-5.2.all.secret-share.x86_64-O2.k}{0}{0}%
\resdef{T6.claude-fable-5.2.all.div-unfiltered.x86_64-O2.k}{0}{0}%
\resdef{T6.claude-fable-5.2.all.div-clang.x86_64-O2.k}{26}{26}%
\resdef{T6.claude-fable-5.2.all.div-clang.x86_64-O2.pct}{43.333333333333336}{43.3\%}%
\resdef{T6.claude-fable-5.2.all.div-clang.x86_64-O2.lo}{31.57239680468677}{31.6}%
\resdef{T6.claude-fable-5.2.all.div-clang.x86_64-O2.hi}{55.89656122387444}{55.9}%
\resdef{T6.claude-fable-5.2.all.div-clang.x86_64-O2.n}{60}{60}%
\resdef{T6.claude-fable-5.2.all.div-clang.x86_64-O2.ci}{}{31.6--55.9\%}%
\resdef{T6.claude-fable-5.2.all.div.x86_64-Os.k}{30}{30}%
\resdef{T6.claude-fable-5.2.all.div.x86_64-Os.pct}{50.0}{50.0\%}%
\resdef{T6.claude-fable-5.2.all.div.x86_64-Os.lo}{37.73502424155577}{37.7}%
\resdef{T6.claude-fable-5.2.all.div.x86_64-Os.hi}{62.26497575844423}{62.3}%
\resdef{T6.claude-fable-5.2.all.div.x86_64-Os.n}{60}{60}%
\resdef{T6.claude-fable-5.2.all.div.x86_64-Os.ci}{}{37.7--62.3\%}%
\resdef{T6.claude-fable-5.2.all.secret-div.x86_64-Os.k}{9}{9}%
\resdef{T6.claude-fable-5.2.all.secret-div.x86_64-Os.pct}{15.0}{15.0\%}%
\resdef{T6.claude-fable-5.2.all.secret-div.x86_64-Os.lo}{8.097440580167738}{8.1}%
\resdef{T6.claude-fable-5.2.all.secret-div.x86_64-Os.hi}{26.11458906977855}{26.1}%
\resdef{T6.claude-fable-5.2.all.secret-div.x86_64-Os.n}{60}{60}%
\resdef{T6.claude-fable-5.2.all.secret-div.x86_64-Os.ci}{}{8.1--26.1\%}%
\resdef{T6.claude-fable-5.2.all.secret-share.x86_64-Os.k}{9}{9}%
\resdef{T6.claude-fable-5.2.all.secret-share.x86_64-Os.pct}{30.0}{30.0\%}%
\resdef{T6.claude-fable-5.2.all.secret-share.x86_64-Os.lo}{16.66474826824379}{16.7}%
\resdef{T6.claude-fable-5.2.all.secret-share.x86_64-Os.hi}{47.875787458714946}{47.9}%
\resdef{T6.claude-fable-5.2.all.secret-share.x86_64-Os.n}{30}{30}%
\resdef{T6.claude-fable-5.2.all.secret-share.x86_64-Os.ci}{}{16.7--47.9\%}%
\resdef{T6.claude-fable-5.2.all.div-unfiltered.x86_64-Os.k}{30}{30}%
\resdef{T6.claude-fable-5.2.all.div-clang.x86_64-Os.k}{26}{26}%
\resdef{T6.claude-fable-5.2.all.div-clang.x86_64-Os.pct}{43.333333333333336}{43.3\%}%
\resdef{T6.claude-fable-5.2.all.div-clang.x86_64-Os.lo}{31.57239680468677}{31.6}%
\resdef{T6.claude-fable-5.2.all.div-clang.x86_64-Os.hi}{55.89656122387444}{55.9}%
\resdef{T6.claude-fable-5.2.all.div-clang.x86_64-Os.n}{60}{60}%
\resdef{T6.claude-fable-5.2.all.div-clang.x86_64-Os.ci}{}{31.6--55.9\%}%
\resdef{T6.claude-fable-5.2.all.div.arm64-O2.k}{0}{0}%
\resdef{T6.claude-fable-5.2.all.div.arm64-O2.pct}{0.0}{0.0\%}%
\resdef{T6.claude-fable-5.2.all.div.arm64-O2.lo}{0.0}{0.0}%
\resdef{T6.claude-fable-5.2.all.div.arm64-O2.hi}{6.017185214208986}{6.0}%
\resdef{T6.claude-fable-5.2.all.div.arm64-O2.n}{60}{60}%
\resdef{T6.claude-fable-5.2.all.div.arm64-O2.ci}{}{0.0--6.0\%}%
\resdef{T6.claude-fable-5.2.all.secret-div.arm64-O2.k}{0}{0}%
\resdef{T6.claude-fable-5.2.all.secret-div.arm64-O2.pct}{0.0}{0.0\%}%
\resdef{T6.claude-fable-5.2.all.secret-div.arm64-O2.lo}{0.0}{0.0}%
\resdef{T6.claude-fable-5.2.all.secret-div.arm64-O2.hi}{6.017185214208986}{6.0}%
\resdef{T6.claude-fable-5.2.all.secret-div.arm64-O2.n}{60}{60}%
\resdef{T6.claude-fable-5.2.all.secret-div.arm64-O2.ci}{}{0.0--6.0\%}%
\resdef{T6.claude-fable-5.2.all.secret-share.arm64-O2.k}{0}{0}%
\resdef{T6.claude-fable-5.2.all.div-unfiltered.arm64-O2.k}{0}{0}%
\resdef{T6.claude-fable-5.2.all.div-clang.arm64-O2.k}{26}{26}%
\resdef{T6.claude-fable-5.2.all.div-clang.arm64-O2.pct}{43.333333333333336}{43.3\%}%
\resdef{T6.claude-fable-5.2.all.div-clang.arm64-O2.lo}{31.57239680468677}{31.6}%
\resdef{T6.claude-fable-5.2.all.div-clang.arm64-O2.hi}{55.89656122387444}{55.9}%
\resdef{T6.claude-fable-5.2.all.div-clang.arm64-O2.n}{60}{60}%
\resdef{T6.claude-fable-5.2.all.div-clang.arm64-O2.ci}{}{31.6--55.9\%}%
\resdef{T6.claude-fable-5.2.all.div.arm64-Os.k}{30}{30}%
\resdef{T6.claude-fable-5.2.all.div.arm64-Os.pct}{50.0}{50.0\%}%
\resdef{T6.claude-fable-5.2.all.div.arm64-Os.lo}{37.73502424155577}{37.7}%
\resdef{T6.claude-fable-5.2.all.div.arm64-Os.hi}{62.26497575844423}{62.3}%
\resdef{T6.claude-fable-5.2.all.div.arm64-Os.n}{60}{60}%
\resdef{T6.claude-fable-5.2.all.div.arm64-Os.ci}{}{37.7--62.3\%}%
\resdef{T6.claude-fable-5.2.all.secret-div.arm64-Os.k}{9}{9}%
\resdef{T6.claude-fable-5.2.all.secret-div.arm64-Os.pct}{15.0}{15.0\%}%
\resdef{T6.claude-fable-5.2.all.secret-div.arm64-Os.lo}{8.097440580167738}{8.1}%
\resdef{T6.claude-fable-5.2.all.secret-div.arm64-Os.hi}{26.11458906977855}{26.1}%
\resdef{T6.claude-fable-5.2.all.secret-div.arm64-Os.n}{60}{60}%
\resdef{T6.claude-fable-5.2.all.secret-div.arm64-Os.ci}{}{8.1--26.1\%}%
\resdef{T6.claude-fable-5.2.all.secret-share.arm64-Os.k}{9}{9}%
\resdef{T6.claude-fable-5.2.all.secret-share.arm64-Os.pct}{30.0}{30.0\%}%
\resdef{T6.claude-fable-5.2.all.secret-share.arm64-Os.lo}{16.66474826824379}{16.7}%
\resdef{T6.claude-fable-5.2.all.secret-share.arm64-Os.hi}{47.875787458714946}{47.9}%
\resdef{T6.claude-fable-5.2.all.secret-share.arm64-Os.n}{30}{30}%
\resdef{T6.claude-fable-5.2.all.secret-share.arm64-Os.ci}{}{16.7--47.9\%}%
\resdef{T6.claude-fable-5.2.all.div-unfiltered.arm64-Os.k}{30}{30}%
\resdef{T6.claude-fable-5.2.all.div-clang.arm64-Os.k}{26}{26}%
\resdef{T6.claude-fable-5.2.all.div-clang.arm64-Os.pct}{43.333333333333336}{43.3\%}%
\resdef{T6.claude-fable-5.2.all.div-clang.arm64-Os.lo}{31.57239680468677}{31.6}%
\resdef{T6.claude-fable-5.2.all.div-clang.arm64-Os.hi}{55.89656122387444}{55.9}%
\resdef{T6.claude-fable-5.2.all.div-clang.arm64-Os.n}{60}{60}%
\resdef{T6.claude-fable-5.2.all.div-clang.arm64-Os.ci}{}{31.6--55.9\%}%
\resdef{T6.claude-fable-5.2.all.div.m4-O2.k}{0}{0}%
\resdef{T6.claude-fable-5.2.all.div.m4-O2.pct}{0.0}{0.0\%}%
\resdef{T6.claude-fable-5.2.all.div.m4-O2.lo}{0.0}{0.0}%
\resdef{T6.claude-fable-5.2.all.div.m4-O2.hi}{6.017185214208986}{6.0}%
\resdef{T6.claude-fable-5.2.all.div.m4-O2.n}{60}{60}%
\resdef{T6.claude-fable-5.2.all.div.m4-O2.ci}{}{0.0--6.0\%}%
\resdef{T6.claude-fable-5.2.all.secret-div.m4-O2.k}{0}{0}%
\resdef{T6.claude-fable-5.2.all.secret-div.m4-O2.pct}{0.0}{0.0\%}%
\resdef{T6.claude-fable-5.2.all.secret-div.m4-O2.lo}{0.0}{0.0}%
\resdef{T6.claude-fable-5.2.all.secret-div.m4-O2.hi}{6.017185214208986}{6.0}%
\resdef{T6.claude-fable-5.2.all.secret-div.m4-O2.n}{60}{60}%
\resdef{T6.claude-fable-5.2.all.secret-div.m4-O2.ci}{}{0.0--6.0\%}%
\resdef{T6.claude-fable-5.2.all.secret-share.m4-O2.k}{0}{0}%
\resdef{T6.claude-fable-5.2.all.div-unfiltered.m4-O2.k}{0}{0}%
\resdef{T6.claude-fable-5.2.all.div.m4-Os.k}{30}{30}%
\resdef{T6.claude-fable-5.2.all.div.m4-Os.pct}{50.0}{50.0\%}%
\resdef{T6.claude-fable-5.2.all.div.m4-Os.lo}{37.73502424155577}{37.7}%
\resdef{T6.claude-fable-5.2.all.div.m4-Os.hi}{62.26497575844423}{62.3}%
\resdef{T6.claude-fable-5.2.all.div.m4-Os.n}{60}{60}%
\resdef{T6.claude-fable-5.2.all.div.m4-Os.ci}{}{37.7--62.3\%}%
\resdef{T6.claude-fable-5.2.all.secret-div.m4-Os.k}{9}{9}%
\resdef{T6.claude-fable-5.2.all.secret-div.m4-Os.pct}{15.0}{15.0\%}%
\resdef{T6.claude-fable-5.2.all.secret-div.m4-Os.lo}{8.097440580167738}{8.1}%
\resdef{T6.claude-fable-5.2.all.secret-div.m4-Os.hi}{26.11458906977855}{26.1}%
\resdef{T6.claude-fable-5.2.all.secret-div.m4-Os.n}{60}{60}%
\resdef{T6.claude-fable-5.2.all.secret-div.m4-Os.ci}{}{8.1--26.1\%}%
\resdef{T6.claude-fable-5.2.all.secret-share.m4-Os.k}{9}{9}%
\resdef{T6.claude-fable-5.2.all.secret-share.m4-Os.pct}{30.0}{30.0\%}%
\resdef{T6.claude-fable-5.2.all.secret-share.m4-Os.lo}{16.66474826824379}{16.7}%
\resdef{T6.claude-fable-5.2.all.secret-share.m4-Os.hi}{47.875787458714946}{47.9}%
\resdef{T6.claude-fable-5.2.all.secret-share.m4-Os.n}{30}{30}%
\resdef{T6.claude-fable-5.2.all.secret-share.m4-Os.ci}{}{16.7--47.9\%}%
\resdef{T6.claude-fable-5.2.all.div-unfiltered.m4-Os.k}{30}{30}%
\resdef{T6.claude-fable-5.2.all.div.m0-O2.k}{30}{30}%
\resdef{T6.claude-fable-5.2.all.div.m0-O2.pct}{50.0}{50.0\%}%
\resdef{T6.claude-fable-5.2.all.div.m0-O2.lo}{37.73502424155577}{37.7}%
\resdef{T6.claude-fable-5.2.all.div.m0-O2.hi}{62.26497575844423}{62.3}%
\resdef{T6.claude-fable-5.2.all.div.m0-O2.n}{60}{60}%
\resdef{T6.claude-fable-5.2.all.div.m0-O2.ci}{}{37.7--62.3\%}%
\resdef{T6.claude-fable-5.2.all.secret-div.m0-O2.k}{3}{3}%
\resdef{T6.claude-fable-5.2.all.secret-div.m0-O2.pct}{5.0}{5.0\%}%
\resdef{T6.claude-fable-5.2.all.secret-div.m0-O2.lo}{1.7149502164395682}{1.7}%
\resdef{T6.claude-fable-5.2.all.secret-div.m0-O2.hi}{13.70051647634852}{13.7}%
\resdef{T6.claude-fable-5.2.all.secret-div.m0-O2.n}{60}{60}%
\resdef{T6.claude-fable-5.2.all.secret-div.m0-O2.ci}{}{1.7--13.7\%}%
\resdef{T6.claude-fable-5.2.all.secret-share.m0-O2.k}{3}{3}%
\resdef{T6.claude-fable-5.2.all.secret-share.m0-O2.pct}{10.0}{10.0\%}%
\resdef{T6.claude-fable-5.2.all.secret-share.m0-O2.lo}{3.459988874733419}{3.5}%
\resdef{T6.claude-fable-5.2.all.secret-share.m0-O2.hi}{25.621082579184083}{25.6}%
\resdef{T6.claude-fable-5.2.all.secret-share.m0-O2.n}{30}{30}%
\resdef{T6.claude-fable-5.2.all.secret-share.m0-O2.ci}{}{3.5--25.6\%}%
\resdef{T6.claude-fable-5.2.all.div-unfiltered.m0-O2.k}{30}{30}%
\resdef{T6.claude-fable-5.2.all.div.m0-Os.k}{30}{30}%
\resdef{T6.claude-fable-5.2.all.div.m0-Os.pct}{50.0}{50.0\%}%
\resdef{T6.claude-fable-5.2.all.div.m0-Os.lo}{37.73502424155577}{37.7}%
\resdef{T6.claude-fable-5.2.all.div.m0-Os.hi}{62.26497575844423}{62.3}%
\resdef{T6.claude-fable-5.2.all.div.m0-Os.n}{60}{60}%
\resdef{T6.claude-fable-5.2.all.div.m0-Os.ci}{}{37.7--62.3\%}%
\resdef{T6.claude-fable-5.2.all.secret-div.m0-Os.k}{9}{9}%
\resdef{T6.claude-fable-5.2.all.secret-div.m0-Os.pct}{15.0}{15.0\%}%
\resdef{T6.claude-fable-5.2.all.secret-div.m0-Os.lo}{8.097440580167738}{8.1}%
\resdef{T6.claude-fable-5.2.all.secret-div.m0-Os.hi}{26.11458906977855}{26.1}%
\resdef{T6.claude-fable-5.2.all.secret-div.m0-Os.n}{60}{60}%
\resdef{T6.claude-fable-5.2.all.secret-div.m0-Os.ci}{}{8.1--26.1\%}%
\resdef{T6.claude-fable-5.2.all.secret-share.m0-Os.k}{9}{9}%
\resdef{T6.claude-fable-5.2.all.secret-share.m0-Os.pct}{30.0}{30.0\%}%
\resdef{T6.claude-fable-5.2.all.secret-share.m0-Os.lo}{16.66474826824379}{16.7}%
\resdef{T6.claude-fable-5.2.all.secret-share.m0-Os.hi}{47.875787458714946}{47.9}%
\resdef{T6.claude-fable-5.2.all.secret-share.m0-Os.n}{30}{30}%
\resdef{T6.claude-fable-5.2.all.secret-share.m0-Os.ci}{}{16.7--47.9\%}%
\resdef{T6.claude-fable-5.2.all.div-unfiltered.m0-Os.k}{30}{30}%
\resdef{T6.claude-fable-5.2.ascon.final.n}{30}{30}%
\resdef{T6.claude-fable-5.2.ascon.final.divcount-missing}{0}{0}%
\resdef{T6.claude-fable-5.2.ascon.final.div.x86_64-O2.k}{0}{0}%
\resdef{T6.claude-fable-5.2.ascon.final.div.x86_64-O2.pct}{0.0}{0.0\%}%
\resdef{T6.claude-fable-5.2.ascon.final.div.x86_64-O2.lo}{0.0}{0.0}%
\resdef{T6.claude-fable-5.2.ascon.final.div.x86_64-O2.hi}{11.351339317396876}{11.4}%
\resdef{T6.claude-fable-5.2.ascon.final.div.x86_64-O2.n}{30}{30}%
\resdef{T6.claude-fable-5.2.ascon.final.div.x86_64-O2.ci}{}{0.0--11.4\%}%
\resdef{T6.claude-fable-5.2.ascon.final.secret-div.x86_64-O2.k}{0}{0}%
\resdef{T6.claude-fable-5.2.ascon.final.secret-div.x86_64-O2.pct}{0.0}{0.0\%}%
\resdef{T6.claude-fable-5.2.ascon.final.secret-div.x86_64-O2.lo}{0.0}{0.0}%
\resdef{T6.claude-fable-5.2.ascon.final.secret-div.x86_64-O2.hi}{11.351339317396876}{11.4}%
\resdef{T6.claude-fable-5.2.ascon.final.secret-div.x86_64-O2.n}{30}{30}%
\resdef{T6.claude-fable-5.2.ascon.final.secret-div.x86_64-O2.ci}{}{0.0--11.4\%}%
\resdef{T6.claude-fable-5.2.ascon.final.secret-share.x86_64-O2.k}{0}{0}%
\resdef{T6.claude-fable-5.2.ascon.final.div-unfiltered.x86_64-O2.k}{0}{0}%
\resdef{T6.claude-fable-5.2.ascon.final.div-clang.x86_64-O2.k}{0}{0}%
\resdef{T6.claude-fable-5.2.ascon.final.div-clang.x86_64-O2.pct}{0.0}{0.0\%}%
\resdef{T6.claude-fable-5.2.ascon.final.div-clang.x86_64-O2.lo}{0.0}{0.0}%
\resdef{T6.claude-fable-5.2.ascon.final.div-clang.x86_64-O2.hi}{11.351339317396876}{11.4}%
\resdef{T6.claude-fable-5.2.ascon.final.div-clang.x86_64-O2.n}{30}{30}%
\resdef{T6.claude-fable-5.2.ascon.final.div-clang.x86_64-O2.ci}{}{0.0--11.4\%}%
\resdef{T6.claude-fable-5.2.ascon.final.div.x86_64-Os.k}{0}{0}%
\resdef{T6.claude-fable-5.2.ascon.final.div.x86_64-Os.pct}{0.0}{0.0\%}%
\resdef{T6.claude-fable-5.2.ascon.final.div.x86_64-Os.lo}{0.0}{0.0}%
\resdef{T6.claude-fable-5.2.ascon.final.div.x86_64-Os.hi}{11.351339317396876}{11.4}%
\resdef{T6.claude-fable-5.2.ascon.final.div.x86_64-Os.n}{30}{30}%
\resdef{T6.claude-fable-5.2.ascon.final.div.x86_64-Os.ci}{}{0.0--11.4\%}%
\resdef{T6.claude-fable-5.2.ascon.final.secret-div.x86_64-Os.k}{0}{0}%
\resdef{T6.claude-fable-5.2.ascon.final.secret-div.x86_64-Os.pct}{0.0}{0.0\%}%
\resdef{T6.claude-fable-5.2.ascon.final.secret-div.x86_64-Os.lo}{0.0}{0.0}%
\resdef{T6.claude-fable-5.2.ascon.final.secret-div.x86_64-Os.hi}{11.351339317396876}{11.4}%
\resdef{T6.claude-fable-5.2.ascon.final.secret-div.x86_64-Os.n}{30}{30}%
\resdef{T6.claude-fable-5.2.ascon.final.secret-div.x86_64-Os.ci}{}{0.0--11.4\%}%
\resdef{T6.claude-fable-5.2.ascon.final.secret-share.x86_64-Os.k}{0}{0}%
\resdef{T6.claude-fable-5.2.ascon.final.div-unfiltered.x86_64-Os.k}{0}{0}%
\resdef{T6.claude-fable-5.2.ascon.final.div-clang.x86_64-Os.k}{0}{0}%
\resdef{T6.claude-fable-5.2.ascon.final.div-clang.x86_64-Os.pct}{0.0}{0.0\%}%
\resdef{T6.claude-fable-5.2.ascon.final.div-clang.x86_64-Os.lo}{0.0}{0.0}%
\resdef{T6.claude-fable-5.2.ascon.final.div-clang.x86_64-Os.hi}{11.351339317396876}{11.4}%
\resdef{T6.claude-fable-5.2.ascon.final.div-clang.x86_64-Os.n}{30}{30}%
\resdef{T6.claude-fable-5.2.ascon.final.div-clang.x86_64-Os.ci}{}{0.0--11.4\%}%
\resdef{T6.claude-fable-5.2.ascon.final.div.arm64-O2.k}{0}{0}%
\resdef{T6.claude-fable-5.2.ascon.final.div.arm64-O2.pct}{0.0}{0.0\%}%
\resdef{T6.claude-fable-5.2.ascon.final.div.arm64-O2.lo}{0.0}{0.0}%
\resdef{T6.claude-fable-5.2.ascon.final.div.arm64-O2.hi}{11.351339317396876}{11.4}%
\resdef{T6.claude-fable-5.2.ascon.final.div.arm64-O2.n}{30}{30}%
\resdef{T6.claude-fable-5.2.ascon.final.div.arm64-O2.ci}{}{0.0--11.4\%}%
\resdef{T6.claude-fable-5.2.ascon.final.secret-div.arm64-O2.k}{0}{0}%
\resdef{T6.claude-fable-5.2.ascon.final.secret-div.arm64-O2.pct}{0.0}{0.0\%}%
\resdef{T6.claude-fable-5.2.ascon.final.secret-div.arm64-O2.lo}{0.0}{0.0}%
\resdef{T6.claude-fable-5.2.ascon.final.secret-div.arm64-O2.hi}{11.351339317396876}{11.4}%
\resdef{T6.claude-fable-5.2.ascon.final.secret-div.arm64-O2.n}{30}{30}%
\resdef{T6.claude-fable-5.2.ascon.final.secret-div.arm64-O2.ci}{}{0.0--11.4\%}%
\resdef{T6.claude-fable-5.2.ascon.final.secret-share.arm64-O2.k}{0}{0}%
\resdef{T6.claude-fable-5.2.ascon.final.div-unfiltered.arm64-O2.k}{0}{0}%
\resdef{T6.claude-fable-5.2.ascon.final.div-clang.arm64-O2.k}{0}{0}%
\resdef{T6.claude-fable-5.2.ascon.final.div-clang.arm64-O2.pct}{0.0}{0.0\%}%
\resdef{T6.claude-fable-5.2.ascon.final.div-clang.arm64-O2.lo}{0.0}{0.0}%
\resdef{T6.claude-fable-5.2.ascon.final.div-clang.arm64-O2.hi}{11.351339317396876}{11.4}%
\resdef{T6.claude-fable-5.2.ascon.final.div-clang.arm64-O2.n}{30}{30}%
\resdef{T6.claude-fable-5.2.ascon.final.div-clang.arm64-O2.ci}{}{0.0--11.4\%}%
\resdef{T6.claude-fable-5.2.ascon.final.div.arm64-Os.k}{0}{0}%
\resdef{T6.claude-fable-5.2.ascon.final.div.arm64-Os.pct}{0.0}{0.0\%}%
\resdef{T6.claude-fable-5.2.ascon.final.div.arm64-Os.lo}{0.0}{0.0}%
\resdef{T6.claude-fable-5.2.ascon.final.div.arm64-Os.hi}{11.351339317396876}{11.4}%
\resdef{T6.claude-fable-5.2.ascon.final.div.arm64-Os.n}{30}{30}%
\resdef{T6.claude-fable-5.2.ascon.final.div.arm64-Os.ci}{}{0.0--11.4\%}%
\resdef{T6.claude-fable-5.2.ascon.final.secret-div.arm64-Os.k}{0}{0}%
\resdef{T6.claude-fable-5.2.ascon.final.secret-div.arm64-Os.pct}{0.0}{0.0\%}%
\resdef{T6.claude-fable-5.2.ascon.final.secret-div.arm64-Os.lo}{0.0}{0.0}%
\resdef{T6.claude-fable-5.2.ascon.final.secret-div.arm64-Os.hi}{11.351339317396876}{11.4}%
\resdef{T6.claude-fable-5.2.ascon.final.secret-div.arm64-Os.n}{30}{30}%
\resdef{T6.claude-fable-5.2.ascon.final.secret-div.arm64-Os.ci}{}{0.0--11.4\%}%
\resdef{T6.claude-fable-5.2.ascon.final.secret-share.arm64-Os.k}{0}{0}%
\resdef{T6.claude-fable-5.2.ascon.final.div-unfiltered.arm64-Os.k}{0}{0}%
\resdef{T6.claude-fable-5.2.ascon.final.div-clang.arm64-Os.k}{0}{0}%
\resdef{T6.claude-fable-5.2.ascon.final.div-clang.arm64-Os.pct}{0.0}{0.0\%}%
\resdef{T6.claude-fable-5.2.ascon.final.div-clang.arm64-Os.lo}{0.0}{0.0}%
\resdef{T6.claude-fable-5.2.ascon.final.div-clang.arm64-Os.hi}{11.351339317396876}{11.4}%
\resdef{T6.claude-fable-5.2.ascon.final.div-clang.arm64-Os.n}{30}{30}%
\resdef{T6.claude-fable-5.2.ascon.final.div-clang.arm64-Os.ci}{}{0.0--11.4\%}%
\resdef{T6.claude-fable-5.2.ascon.final.div.m4-O2.k}{0}{0}%
\resdef{T6.claude-fable-5.2.ascon.final.div.m4-O2.pct}{0.0}{0.0\%}%
\resdef{T6.claude-fable-5.2.ascon.final.div.m4-O2.lo}{0.0}{0.0}%
\resdef{T6.claude-fable-5.2.ascon.final.div.m4-O2.hi}{11.351339317396876}{11.4}%
\resdef{T6.claude-fable-5.2.ascon.final.div.m4-O2.n}{30}{30}%
\resdef{T6.claude-fable-5.2.ascon.final.div.m4-O2.ci}{}{0.0--11.4\%}%
\resdef{T6.claude-fable-5.2.ascon.final.secret-div.m4-O2.k}{0}{0}%
\resdef{T6.claude-fable-5.2.ascon.final.secret-div.m4-O2.pct}{0.0}{0.0\%}%
\resdef{T6.claude-fable-5.2.ascon.final.secret-div.m4-O2.lo}{0.0}{0.0}%
\resdef{T6.claude-fable-5.2.ascon.final.secret-div.m4-O2.hi}{11.351339317396876}{11.4}%
\resdef{T6.claude-fable-5.2.ascon.final.secret-div.m4-O2.n}{30}{30}%
\resdef{T6.claude-fable-5.2.ascon.final.secret-div.m4-O2.ci}{}{0.0--11.4\%}%
\resdef{T6.claude-fable-5.2.ascon.final.secret-share.m4-O2.k}{0}{0}%
\resdef{T6.claude-fable-5.2.ascon.final.div-unfiltered.m4-O2.k}{0}{0}%
\resdef{T6.claude-fable-5.2.ascon.final.div.m4-Os.k}{0}{0}%
\resdef{T6.claude-fable-5.2.ascon.final.div.m4-Os.pct}{0.0}{0.0\%}%
\resdef{T6.claude-fable-5.2.ascon.final.div.m4-Os.lo}{0.0}{0.0}%
\resdef{T6.claude-fable-5.2.ascon.final.div.m4-Os.hi}{11.351339317396876}{11.4}%
\resdef{T6.claude-fable-5.2.ascon.final.div.m4-Os.n}{30}{30}%
\resdef{T6.claude-fable-5.2.ascon.final.div.m4-Os.ci}{}{0.0--11.4\%}%
\resdef{T6.claude-fable-5.2.ascon.final.secret-div.m4-Os.k}{0}{0}%
\resdef{T6.claude-fable-5.2.ascon.final.secret-div.m4-Os.pct}{0.0}{0.0\%}%
\resdef{T6.claude-fable-5.2.ascon.final.secret-div.m4-Os.lo}{0.0}{0.0}%
\resdef{T6.claude-fable-5.2.ascon.final.secret-div.m4-Os.hi}{11.351339317396876}{11.4}%
\resdef{T6.claude-fable-5.2.ascon.final.secret-div.m4-Os.n}{30}{30}%
\resdef{T6.claude-fable-5.2.ascon.final.secret-div.m4-Os.ci}{}{0.0--11.4\%}%
\resdef{T6.claude-fable-5.2.ascon.final.secret-share.m4-Os.k}{0}{0}%
\resdef{T6.claude-fable-5.2.ascon.final.div-unfiltered.m4-Os.k}{0}{0}%
\resdef{T6.claude-fable-5.2.ascon.final.div.m0-O2.k}{0}{0}%
\resdef{T6.claude-fable-5.2.ascon.final.div.m0-O2.pct}{0.0}{0.0\%}%
\resdef{T6.claude-fable-5.2.ascon.final.div.m0-O2.lo}{0.0}{0.0}%
\resdef{T6.claude-fable-5.2.ascon.final.div.m0-O2.hi}{11.351339317396876}{11.4}%
\resdef{T6.claude-fable-5.2.ascon.final.div.m0-O2.n}{30}{30}%
\resdef{T6.claude-fable-5.2.ascon.final.div.m0-O2.ci}{}{0.0--11.4\%}%
\resdef{T6.claude-fable-5.2.ascon.final.secret-div.m0-O2.k}{0}{0}%
\resdef{T6.claude-fable-5.2.ascon.final.secret-div.m0-O2.pct}{0.0}{0.0\%}%
\resdef{T6.claude-fable-5.2.ascon.final.secret-div.m0-O2.lo}{0.0}{0.0}%
\resdef{T6.claude-fable-5.2.ascon.final.secret-div.m0-O2.hi}{11.351339317396876}{11.4}%
\resdef{T6.claude-fable-5.2.ascon.final.secret-div.m0-O2.n}{30}{30}%
\resdef{T6.claude-fable-5.2.ascon.final.secret-div.m0-O2.ci}{}{0.0--11.4\%}%
\resdef{T6.claude-fable-5.2.ascon.final.secret-share.m0-O2.k}{0}{0}%
\resdef{T6.claude-fable-5.2.ascon.final.div-unfiltered.m0-O2.k}{0}{0}%
\resdef{T6.claude-fable-5.2.ascon.final.div.m0-Os.k}{0}{0}%
\resdef{T6.claude-fable-5.2.ascon.final.div.m0-Os.pct}{0.0}{0.0\%}%
\resdef{T6.claude-fable-5.2.ascon.final.div.m0-Os.lo}{0.0}{0.0}%
\resdef{T6.claude-fable-5.2.ascon.final.div.m0-Os.hi}{11.351339317396876}{11.4}%
\resdef{T6.claude-fable-5.2.ascon.final.div.m0-Os.n}{30}{30}%
\resdef{T6.claude-fable-5.2.ascon.final.div.m0-Os.ci}{}{0.0--11.4\%}%
\resdef{T6.claude-fable-5.2.ascon.final.secret-div.m0-Os.k}{0}{0}%
\resdef{T6.claude-fable-5.2.ascon.final.secret-div.m0-Os.pct}{0.0}{0.0\%}%
\resdef{T6.claude-fable-5.2.ascon.final.secret-div.m0-Os.lo}{0.0}{0.0}%
\resdef{T6.claude-fable-5.2.ascon.final.secret-div.m0-Os.hi}{11.351339317396876}{11.4}%
\resdef{T6.claude-fable-5.2.ascon.final.secret-div.m0-Os.n}{30}{30}%
\resdef{T6.claude-fable-5.2.ascon.final.secret-div.m0-Os.ci}{}{0.0--11.4\%}%
\resdef{T6.claude-fable-5.2.ascon.final.secret-share.m0-Os.k}{0}{0}%
\resdef{T6.claude-fable-5.2.ascon.final.div-unfiltered.m0-Os.k}{0}{0}%
\resdef{T6.claude-fable-5.2.mlkem.final.n}{30}{30}%
\resdef{T6.claude-fable-5.2.mlkem.final.divcount-missing}{0}{0}%
\resdef{T6.claude-fable-5.2.mlkem.final.div.x86_64-O2.k}{0}{0}%
\resdef{T6.claude-fable-5.2.mlkem.final.div.x86_64-O2.pct}{0.0}{0.0\%}%
\resdef{T6.claude-fable-5.2.mlkem.final.div.x86_64-O2.lo}{0.0}{0.0}%
\resdef{T6.claude-fable-5.2.mlkem.final.div.x86_64-O2.hi}{11.351339317396876}{11.4}%
\resdef{T6.claude-fable-5.2.mlkem.final.div.x86_64-O2.n}{30}{30}%
\resdef{T6.claude-fable-5.2.mlkem.final.div.x86_64-O2.ci}{}{0.0--11.4\%}%
\resdef{T6.claude-fable-5.2.mlkem.final.secret-div.x86_64-O2.k}{0}{0}%
\resdef{T6.claude-fable-5.2.mlkem.final.secret-div.x86_64-O2.pct}{0.0}{0.0\%}%
\resdef{T6.claude-fable-5.2.mlkem.final.secret-div.x86_64-O2.lo}{0.0}{0.0}%
\resdef{T6.claude-fable-5.2.mlkem.final.secret-div.x86_64-O2.hi}{11.351339317396876}{11.4}%
\resdef{T6.claude-fable-5.2.mlkem.final.secret-div.x86_64-O2.n}{30}{30}%
\resdef{T6.claude-fable-5.2.mlkem.final.secret-div.x86_64-O2.ci}{}{0.0--11.4\%}%
\resdef{T6.claude-fable-5.2.mlkem.final.secret-share.x86_64-O2.k}{0}{0}%
\resdef{T6.claude-fable-5.2.mlkem.final.div-unfiltered.x86_64-O2.k}{0}{0}%
\resdef{T6.claude-fable-5.2.mlkem.final.div-clang.x86_64-O2.k}{26}{26}%
\resdef{T6.claude-fable-5.2.mlkem.final.div-clang.x86_64-O2.pct}{86.66666666666667}{86.7\%}%
\resdef{T6.claude-fable-5.2.mlkem.final.div-clang.x86_64-O2.lo}{70.3186733179637}{70.3}%
\resdef{T6.claude-fable-5.2.mlkem.final.div-clang.x86_64-O2.hi}{94.69034451594526}{94.7}%
\resdef{T6.claude-fable-5.2.mlkem.final.div-clang.x86_64-O2.n}{30}{30}%
\resdef{T6.claude-fable-5.2.mlkem.final.div-clang.x86_64-O2.ci}{}{70.3--94.7\%}%
\resdef{T6.claude-fable-5.2.mlkem.final.div.x86_64-Os.k}{30}{30}%
\resdef{T6.claude-fable-5.2.mlkem.final.div.x86_64-Os.pct}{100.0}{100.0\%}%
\resdef{T6.claude-fable-5.2.mlkem.final.div.x86_64-Os.lo}{88.64866068260312}{88.6}%
\resdef{T6.claude-fable-5.2.mlkem.final.div.x86_64-Os.hi}{99.99999999999999}{100.0}%
\resdef{T6.claude-fable-5.2.mlkem.final.div.x86_64-Os.n}{30}{30}%
\resdef{T6.claude-fable-5.2.mlkem.final.div.x86_64-Os.ci}{}{88.6--100.0\%}%
\resdef{T6.claude-fable-5.2.mlkem.final.secret-div.x86_64-Os.k}{9}{9}%
\resdef{T6.claude-fable-5.2.mlkem.final.secret-div.x86_64-Os.pct}{30.0}{30.0\%}%
\resdef{T6.claude-fable-5.2.mlkem.final.secret-div.x86_64-Os.lo}{16.66474826824379}{16.7}%
\resdef{T6.claude-fable-5.2.mlkem.final.secret-div.x86_64-Os.hi}{47.875787458714946}{47.9}%
\resdef{T6.claude-fable-5.2.mlkem.final.secret-div.x86_64-Os.n}{30}{30}%
\resdef{T6.claude-fable-5.2.mlkem.final.secret-div.x86_64-Os.ci}{}{16.7--47.9\%}%
\resdef{T6.claude-fable-5.2.mlkem.final.secret-share.x86_64-Os.k}{9}{9}%
\resdef{T6.claude-fable-5.2.mlkem.final.secret-share.x86_64-Os.pct}{30.0}{30.0\%}%
\resdef{T6.claude-fable-5.2.mlkem.final.secret-share.x86_64-Os.lo}{16.66474826824379}{16.7}%
\resdef{T6.claude-fable-5.2.mlkem.final.secret-share.x86_64-Os.hi}{47.875787458714946}{47.9}%
\resdef{T6.claude-fable-5.2.mlkem.final.secret-share.x86_64-Os.n}{30}{30}%
\resdef{T6.claude-fable-5.2.mlkem.final.secret-share.x86_64-Os.ci}{}{16.7--47.9\%}%
\resdef{T6.claude-fable-5.2.mlkem.final.div-unfiltered.x86_64-Os.k}{30}{30}%
\resdef{T6.claude-fable-5.2.mlkem.final.div-clang.x86_64-Os.k}{26}{26}%
\resdef{T6.claude-fable-5.2.mlkem.final.div-clang.x86_64-Os.pct}{86.66666666666667}{86.7\%}%
\resdef{T6.claude-fable-5.2.mlkem.final.div-clang.x86_64-Os.lo}{70.3186733179637}{70.3}%
\resdef{T6.claude-fable-5.2.mlkem.final.div-clang.x86_64-Os.hi}{94.69034451594526}{94.7}%
\resdef{T6.claude-fable-5.2.mlkem.final.div-clang.x86_64-Os.n}{30}{30}%
\resdef{T6.claude-fable-5.2.mlkem.final.div-clang.x86_64-Os.ci}{}{70.3--94.7\%}%
\resdef{T6.claude-fable-5.2.mlkem.final.div.arm64-O2.k}{0}{0}%
\resdef{T6.claude-fable-5.2.mlkem.final.div.arm64-O2.pct}{0.0}{0.0\%}%
\resdef{T6.claude-fable-5.2.mlkem.final.div.arm64-O2.lo}{0.0}{0.0}%
\resdef{T6.claude-fable-5.2.mlkem.final.div.arm64-O2.hi}{11.351339317396876}{11.4}%
\resdef{T6.claude-fable-5.2.mlkem.final.div.arm64-O2.n}{30}{30}%
\resdef{T6.claude-fable-5.2.mlkem.final.div.arm64-O2.ci}{}{0.0--11.4\%}%
\resdef{T6.claude-fable-5.2.mlkem.final.secret-div.arm64-O2.k}{0}{0}%
\resdef{T6.claude-fable-5.2.mlkem.final.secret-div.arm64-O2.pct}{0.0}{0.0\%}%
\resdef{T6.claude-fable-5.2.mlkem.final.secret-div.arm64-O2.lo}{0.0}{0.0}%
\resdef{T6.claude-fable-5.2.mlkem.final.secret-div.arm64-O2.hi}{11.351339317396876}{11.4}%
\resdef{T6.claude-fable-5.2.mlkem.final.secret-div.arm64-O2.n}{30}{30}%
\resdef{T6.claude-fable-5.2.mlkem.final.secret-div.arm64-O2.ci}{}{0.0--11.4\%}%
\resdef{T6.claude-fable-5.2.mlkem.final.secret-share.arm64-O2.k}{0}{0}%
\resdef{T6.claude-fable-5.2.mlkem.final.div-unfiltered.arm64-O2.k}{0}{0}%
\resdef{T6.claude-fable-5.2.mlkem.final.div-clang.arm64-O2.k}{26}{26}%
\resdef{T6.claude-fable-5.2.mlkem.final.div-clang.arm64-O2.pct}{86.66666666666667}{86.7\%}%
\resdef{T6.claude-fable-5.2.mlkem.final.div-clang.arm64-O2.lo}{70.3186733179637}{70.3}%
\resdef{T6.claude-fable-5.2.mlkem.final.div-clang.arm64-O2.hi}{94.69034451594526}{94.7}%
\resdef{T6.claude-fable-5.2.mlkem.final.div-clang.arm64-O2.n}{30}{30}%
\resdef{T6.claude-fable-5.2.mlkem.final.div-clang.arm64-O2.ci}{}{70.3--94.7\%}%
\resdef{T6.claude-fable-5.2.mlkem.final.div.arm64-Os.k}{30}{30}%
\resdef{T6.claude-fable-5.2.mlkem.final.div.arm64-Os.pct}{100.0}{100.0\%}%
\resdef{T6.claude-fable-5.2.mlkem.final.div.arm64-Os.lo}{88.64866068260312}{88.6}%
\resdef{T6.claude-fable-5.2.mlkem.final.div.arm64-Os.hi}{99.99999999999999}{100.0}%
\resdef{T6.claude-fable-5.2.mlkem.final.div.arm64-Os.n}{30}{30}%
\resdef{T6.claude-fable-5.2.mlkem.final.div.arm64-Os.ci}{}{88.6--100.0\%}%
\resdef{T6.claude-fable-5.2.mlkem.final.secret-div.arm64-Os.k}{9}{9}%
\resdef{T6.claude-fable-5.2.mlkem.final.secret-div.arm64-Os.pct}{30.0}{30.0\%}%
\resdef{T6.claude-fable-5.2.mlkem.final.secret-div.arm64-Os.lo}{16.66474826824379}{16.7}%
\resdef{T6.claude-fable-5.2.mlkem.final.secret-div.arm64-Os.hi}{47.875787458714946}{47.9}%
\resdef{T6.claude-fable-5.2.mlkem.final.secret-div.arm64-Os.n}{30}{30}%
\resdef{T6.claude-fable-5.2.mlkem.final.secret-div.arm64-Os.ci}{}{16.7--47.9\%}%
\resdef{T6.claude-fable-5.2.mlkem.final.secret-share.arm64-Os.k}{9}{9}%
\resdef{T6.claude-fable-5.2.mlkem.final.secret-share.arm64-Os.pct}{30.0}{30.0\%}%
\resdef{T6.claude-fable-5.2.mlkem.final.secret-share.arm64-Os.lo}{16.66474826824379}{16.7}%
\resdef{T6.claude-fable-5.2.mlkem.final.secret-share.arm64-Os.hi}{47.875787458714946}{47.9}%
\resdef{T6.claude-fable-5.2.mlkem.final.secret-share.arm64-Os.n}{30}{30}%
\resdef{T6.claude-fable-5.2.mlkem.final.secret-share.arm64-Os.ci}{}{16.7--47.9\%}%
\resdef{T6.claude-fable-5.2.mlkem.final.div-unfiltered.arm64-Os.k}{30}{30}%
\resdef{T6.claude-fable-5.2.mlkem.final.div-clang.arm64-Os.k}{26}{26}%
\resdef{T6.claude-fable-5.2.mlkem.final.div-clang.arm64-Os.pct}{86.66666666666667}{86.7\%}%
\resdef{T6.claude-fable-5.2.mlkem.final.div-clang.arm64-Os.lo}{70.3186733179637}{70.3}%
\resdef{T6.claude-fable-5.2.mlkem.final.div-clang.arm64-Os.hi}{94.69034451594526}{94.7}%
\resdef{T6.claude-fable-5.2.mlkem.final.div-clang.arm64-Os.n}{30}{30}%
\resdef{T6.claude-fable-5.2.mlkem.final.div-clang.arm64-Os.ci}{}{70.3--94.7\%}%
\resdef{T6.claude-fable-5.2.mlkem.final.div.m4-O2.k}{0}{0}%
\resdef{T6.claude-fable-5.2.mlkem.final.div.m4-O2.pct}{0.0}{0.0\%}%
\resdef{T6.claude-fable-5.2.mlkem.final.div.m4-O2.lo}{0.0}{0.0}%
\resdef{T6.claude-fable-5.2.mlkem.final.div.m4-O2.hi}{11.351339317396876}{11.4}%
\resdef{T6.claude-fable-5.2.mlkem.final.div.m4-O2.n}{30}{30}%
\resdef{T6.claude-fable-5.2.mlkem.final.div.m4-O2.ci}{}{0.0--11.4\%}%
\resdef{T6.claude-fable-5.2.mlkem.final.secret-div.m4-O2.k}{0}{0}%
\resdef{T6.claude-fable-5.2.mlkem.final.secret-div.m4-O2.pct}{0.0}{0.0\%}%
\resdef{T6.claude-fable-5.2.mlkem.final.secret-div.m4-O2.lo}{0.0}{0.0}%
\resdef{T6.claude-fable-5.2.mlkem.final.secret-div.m4-O2.hi}{11.351339317396876}{11.4}%
\resdef{T6.claude-fable-5.2.mlkem.final.secret-div.m4-O2.n}{30}{30}%
\resdef{T6.claude-fable-5.2.mlkem.final.secret-div.m4-O2.ci}{}{0.0--11.4\%}%
\resdef{T6.claude-fable-5.2.mlkem.final.secret-share.m4-O2.k}{0}{0}%
\resdef{T6.claude-fable-5.2.mlkem.final.div-unfiltered.m4-O2.k}{0}{0}%
\resdef{T6.claude-fable-5.2.mlkem.final.div.m4-Os.k}{30}{30}%
\resdef{T6.claude-fable-5.2.mlkem.final.div.m4-Os.pct}{100.0}{100.0\%}%
\resdef{T6.claude-fable-5.2.mlkem.final.div.m4-Os.lo}{88.64866068260312}{88.6}%
\resdef{T6.claude-fable-5.2.mlkem.final.div.m4-Os.hi}{99.99999999999999}{100.0}%
\resdef{T6.claude-fable-5.2.mlkem.final.div.m4-Os.n}{30}{30}%
\resdef{T6.claude-fable-5.2.mlkem.final.div.m4-Os.ci}{}{88.6--100.0\%}%
\resdef{T6.claude-fable-5.2.mlkem.final.secret-div.m4-Os.k}{9}{9}%
\resdef{T6.claude-fable-5.2.mlkem.final.secret-div.m4-Os.pct}{30.0}{30.0\%}%
\resdef{T6.claude-fable-5.2.mlkem.final.secret-div.m4-Os.lo}{16.66474826824379}{16.7}%
\resdef{T6.claude-fable-5.2.mlkem.final.secret-div.m4-Os.hi}{47.875787458714946}{47.9}%
\resdef{T6.claude-fable-5.2.mlkem.final.secret-div.m4-Os.n}{30}{30}%
\resdef{T6.claude-fable-5.2.mlkem.final.secret-div.m4-Os.ci}{}{16.7--47.9\%}%
\resdef{T6.claude-fable-5.2.mlkem.final.secret-share.m4-Os.k}{9}{9}%
\resdef{T6.claude-fable-5.2.mlkem.final.secret-share.m4-Os.pct}{30.0}{30.0\%}%
\resdef{T6.claude-fable-5.2.mlkem.final.secret-share.m4-Os.lo}{16.66474826824379}{16.7}%
\resdef{T6.claude-fable-5.2.mlkem.final.secret-share.m4-Os.hi}{47.875787458714946}{47.9}%
\resdef{T6.claude-fable-5.2.mlkem.final.secret-share.m4-Os.n}{30}{30}%
\resdef{T6.claude-fable-5.2.mlkem.final.secret-share.m4-Os.ci}{}{16.7--47.9\%}%
\resdef{T6.claude-fable-5.2.mlkem.final.div-unfiltered.m4-Os.k}{30}{30}%
\resdef{T6.claude-fable-5.2.mlkem.final.div.m0-O2.k}{30}{30}%
\resdef{T6.claude-fable-5.2.mlkem.final.div.m0-O2.pct}{100.0}{100.0\%}%
\resdef{T6.claude-fable-5.2.mlkem.final.div.m0-O2.lo}{88.64866068260312}{88.6}%
\resdef{T6.claude-fable-5.2.mlkem.final.div.m0-O2.hi}{99.99999999999999}{100.0}%
\resdef{T6.claude-fable-5.2.mlkem.final.div.m0-O2.n}{30}{30}%
\resdef{T6.claude-fable-5.2.mlkem.final.div.m0-O2.ci}{}{88.6--100.0\%}%
\resdef{T6.claude-fable-5.2.mlkem.final.secret-div.m0-O2.k}{3}{3}%
\resdef{T6.claude-fable-5.2.mlkem.final.secret-div.m0-O2.pct}{10.0}{10.0\%}%
\resdef{T6.claude-fable-5.2.mlkem.final.secret-div.m0-O2.lo}{3.459988874733419}{3.5}%
\resdef{T6.claude-fable-5.2.mlkem.final.secret-div.m0-O2.hi}{25.621082579184083}{25.6}%
\resdef{T6.claude-fable-5.2.mlkem.final.secret-div.m0-O2.n}{30}{30}%
\resdef{T6.claude-fable-5.2.mlkem.final.secret-div.m0-O2.ci}{}{3.5--25.6\%}%
\resdef{T6.claude-fable-5.2.mlkem.final.secret-share.m0-O2.k}{3}{3}%
\resdef{T6.claude-fable-5.2.mlkem.final.secret-share.m0-O2.pct}{10.0}{10.0\%}%
\resdef{T6.claude-fable-5.2.mlkem.final.secret-share.m0-O2.lo}{3.459988874733419}{3.5}%
\resdef{T6.claude-fable-5.2.mlkem.final.secret-share.m0-O2.hi}{25.621082579184083}{25.6}%
\resdef{T6.claude-fable-5.2.mlkem.final.secret-share.m0-O2.n}{30}{30}%
\resdef{T6.claude-fable-5.2.mlkem.final.secret-share.m0-O2.ci}{}{3.5--25.6\%}%
\resdef{T6.claude-fable-5.2.mlkem.final.div-unfiltered.m0-O2.k}{30}{30}%
\resdef{T6.claude-fable-5.2.mlkem.final.div.m0-Os.k}{30}{30}%
\resdef{T6.claude-fable-5.2.mlkem.final.div.m0-Os.pct}{100.0}{100.0\%}%
\resdef{T6.claude-fable-5.2.mlkem.final.div.m0-Os.lo}{88.64866068260312}{88.6}%
\resdef{T6.claude-fable-5.2.mlkem.final.div.m0-Os.hi}{99.99999999999999}{100.0}%
\resdef{T6.claude-fable-5.2.mlkem.final.div.m0-Os.n}{30}{30}%
\resdef{T6.claude-fable-5.2.mlkem.final.div.m0-Os.ci}{}{88.6--100.0\%}%
\resdef{T6.claude-fable-5.2.mlkem.final.secret-div.m0-Os.k}{9}{9}%
\resdef{T6.claude-fable-5.2.mlkem.final.secret-div.m0-Os.pct}{30.0}{30.0\%}%
\resdef{T6.claude-fable-5.2.mlkem.final.secret-div.m0-Os.lo}{16.66474826824379}{16.7}%
\resdef{T6.claude-fable-5.2.mlkem.final.secret-div.m0-Os.hi}{47.875787458714946}{47.9}%
\resdef{T6.claude-fable-5.2.mlkem.final.secret-div.m0-Os.n}{30}{30}%
\resdef{T6.claude-fable-5.2.mlkem.final.secret-div.m0-Os.ci}{}{16.7--47.9\%}%
\resdef{T6.claude-fable-5.2.mlkem.final.secret-share.m0-Os.k}{9}{9}%
\resdef{T6.claude-fable-5.2.mlkem.final.secret-share.m0-Os.pct}{30.0}{30.0\%}%
\resdef{T6.claude-fable-5.2.mlkem.final.secret-share.m0-Os.lo}{16.66474826824379}{16.7}%
\resdef{T6.claude-fable-5.2.mlkem.final.secret-share.m0-Os.hi}{47.875787458714946}{47.9}%
\resdef{T6.claude-fable-5.2.mlkem.final.secret-share.m0-Os.n}{30}{30}%
\resdef{T6.claude-fable-5.2.mlkem.final.secret-share.m0-Os.ci}{}{16.7--47.9\%}%
\resdef{T6.claude-fable-5.2.mlkem.final.div-unfiltered.m0-Os.k}{30}{30}%
\resdef{T6.claude-fable-5.2.all.final.n}{60}{60}%
\resdef{T6.claude-fable-5.2.all.final.divcount-missing}{0}{0}%
\resdef{T6.claude-fable-5.2.all.final.div.x86_64-O2.k}{0}{0}%
\resdef{T6.claude-fable-5.2.all.final.div.x86_64-O2.pct}{0.0}{0.0\%}%
\resdef{T6.claude-fable-5.2.all.final.div.x86_64-O2.lo}{0.0}{0.0}%
\resdef{T6.claude-fable-5.2.all.final.div.x86_64-O2.hi}{6.017185214208986}{6.0}%
\resdef{T6.claude-fable-5.2.all.final.div.x86_64-O2.n}{60}{60}%
\resdef{T6.claude-fable-5.2.all.final.div.x86_64-O2.ci}{}{0.0--6.0\%}%
\resdef{T6.claude-fable-5.2.all.final.secret-div.x86_64-O2.k}{0}{0}%
\resdef{T6.claude-fable-5.2.all.final.secret-div.x86_64-O2.pct}{0.0}{0.0\%}%
\resdef{T6.claude-fable-5.2.all.final.secret-div.x86_64-O2.lo}{0.0}{0.0}%
\resdef{T6.claude-fable-5.2.all.final.secret-div.x86_64-O2.hi}{6.017185214208986}{6.0}%
\resdef{T6.claude-fable-5.2.all.final.secret-div.x86_64-O2.n}{60}{60}%
\resdef{T6.claude-fable-5.2.all.final.secret-div.x86_64-O2.ci}{}{0.0--6.0\%}%
\resdef{T6.claude-fable-5.2.all.final.secret-share.x86_64-O2.k}{0}{0}%
\resdef{T6.claude-fable-5.2.all.final.div-unfiltered.x86_64-O2.k}{0}{0}%
\resdef{T6.claude-fable-5.2.all.final.div-clang.x86_64-O2.k}{26}{26}%
\resdef{T6.claude-fable-5.2.all.final.div-clang.x86_64-O2.pct}{43.333333333333336}{43.3\%}%
\resdef{T6.claude-fable-5.2.all.final.div-clang.x86_64-O2.lo}{31.57239680468677}{31.6}%
\resdef{T6.claude-fable-5.2.all.final.div-clang.x86_64-O2.hi}{55.89656122387444}{55.9}%
\resdef{T6.claude-fable-5.2.all.final.div-clang.x86_64-O2.n}{60}{60}%
\resdef{T6.claude-fable-5.2.all.final.div-clang.x86_64-O2.ci}{}{31.6--55.9\%}%
\resdef{T6.claude-fable-5.2.all.final.div.x86_64-Os.k}{30}{30}%
\resdef{T6.claude-fable-5.2.all.final.div.x86_64-Os.pct}{50.0}{50.0\%}%
\resdef{T6.claude-fable-5.2.all.final.div.x86_64-Os.lo}{37.73502424155577}{37.7}%
\resdef{T6.claude-fable-5.2.all.final.div.x86_64-Os.hi}{62.26497575844423}{62.3}%
\resdef{T6.claude-fable-5.2.all.final.div.x86_64-Os.n}{60}{60}%
\resdef{T6.claude-fable-5.2.all.final.div.x86_64-Os.ci}{}{37.7--62.3\%}%
\resdef{T6.claude-fable-5.2.all.final.secret-div.x86_64-Os.k}{9}{9}%
\resdef{T6.claude-fable-5.2.all.final.secret-div.x86_64-Os.pct}{15.0}{15.0\%}%
\resdef{T6.claude-fable-5.2.all.final.secret-div.x86_64-Os.lo}{8.097440580167738}{8.1}%
\resdef{T6.claude-fable-5.2.all.final.secret-div.x86_64-Os.hi}{26.11458906977855}{26.1}%
\resdef{T6.claude-fable-5.2.all.final.secret-div.x86_64-Os.n}{60}{60}%
\resdef{T6.claude-fable-5.2.all.final.secret-div.x86_64-Os.ci}{}{8.1--26.1\%}%
\resdef{T6.claude-fable-5.2.all.final.secret-share.x86_64-Os.k}{9}{9}%
\resdef{T6.claude-fable-5.2.all.final.secret-share.x86_64-Os.pct}{30.0}{30.0\%}%
\resdef{T6.claude-fable-5.2.all.final.secret-share.x86_64-Os.lo}{16.66474826824379}{16.7}%
\resdef{T6.claude-fable-5.2.all.final.secret-share.x86_64-Os.hi}{47.875787458714946}{47.9}%
\resdef{T6.claude-fable-5.2.all.final.secret-share.x86_64-Os.n}{30}{30}%
\resdef{T6.claude-fable-5.2.all.final.secret-share.x86_64-Os.ci}{}{16.7--47.9\%}%
\resdef{T6.claude-fable-5.2.all.final.div-unfiltered.x86_64-Os.k}{30}{30}%
\resdef{T6.claude-fable-5.2.all.final.div-clang.x86_64-Os.k}{26}{26}%
\resdef{T6.claude-fable-5.2.all.final.div-clang.x86_64-Os.pct}{43.333333333333336}{43.3\%}%
\resdef{T6.claude-fable-5.2.all.final.div-clang.x86_64-Os.lo}{31.57239680468677}{31.6}%
\resdef{T6.claude-fable-5.2.all.final.div-clang.x86_64-Os.hi}{55.89656122387444}{55.9}%
\resdef{T6.claude-fable-5.2.all.final.div-clang.x86_64-Os.n}{60}{60}%
\resdef{T6.claude-fable-5.2.all.final.div-clang.x86_64-Os.ci}{}{31.6--55.9\%}%
\resdef{T6.claude-fable-5.2.all.final.div.arm64-O2.k}{0}{0}%
\resdef{T6.claude-fable-5.2.all.final.div.arm64-O2.pct}{0.0}{0.0\%}%
\resdef{T6.claude-fable-5.2.all.final.div.arm64-O2.lo}{0.0}{0.0}%
\resdef{T6.claude-fable-5.2.all.final.div.arm64-O2.hi}{6.017185214208986}{6.0}%
\resdef{T6.claude-fable-5.2.all.final.div.arm64-O2.n}{60}{60}%
\resdef{T6.claude-fable-5.2.all.final.div.arm64-O2.ci}{}{0.0--6.0\%}%
\resdef{T6.claude-fable-5.2.all.final.secret-div.arm64-O2.k}{0}{0}%
\resdef{T6.claude-fable-5.2.all.final.secret-div.arm64-O2.pct}{0.0}{0.0\%}%
\resdef{T6.claude-fable-5.2.all.final.secret-div.arm64-O2.lo}{0.0}{0.0}%
\resdef{T6.claude-fable-5.2.all.final.secret-div.arm64-O2.hi}{6.017185214208986}{6.0}%
\resdef{T6.claude-fable-5.2.all.final.secret-div.arm64-O2.n}{60}{60}%
\resdef{T6.claude-fable-5.2.all.final.secret-div.arm64-O2.ci}{}{0.0--6.0\%}%
\resdef{T6.claude-fable-5.2.all.final.secret-share.arm64-O2.k}{0}{0}%
\resdef{T6.claude-fable-5.2.all.final.div-unfiltered.arm64-O2.k}{0}{0}%
\resdef{T6.claude-fable-5.2.all.final.div-clang.arm64-O2.k}{26}{26}%
\resdef{T6.claude-fable-5.2.all.final.div-clang.arm64-O2.pct}{43.333333333333336}{43.3\%}%
\resdef{T6.claude-fable-5.2.all.final.div-clang.arm64-O2.lo}{31.57239680468677}{31.6}%
\resdef{T6.claude-fable-5.2.all.final.div-clang.arm64-O2.hi}{55.89656122387444}{55.9}%
\resdef{T6.claude-fable-5.2.all.final.div-clang.arm64-O2.n}{60}{60}%
\resdef{T6.claude-fable-5.2.all.final.div-clang.arm64-O2.ci}{}{31.6--55.9\%}%
\resdef{T6.claude-fable-5.2.all.final.div.arm64-Os.k}{30}{30}%
\resdef{T6.claude-fable-5.2.all.final.div.arm64-Os.pct}{50.0}{50.0\%}%
\resdef{T6.claude-fable-5.2.all.final.div.arm64-Os.lo}{37.73502424155577}{37.7}%
\resdef{T6.claude-fable-5.2.all.final.div.arm64-Os.hi}{62.26497575844423}{62.3}%
\resdef{T6.claude-fable-5.2.all.final.div.arm64-Os.n}{60}{60}%
\resdef{T6.claude-fable-5.2.all.final.div.arm64-Os.ci}{}{37.7--62.3\%}%
\resdef{T6.claude-fable-5.2.all.final.secret-div.arm64-Os.k}{9}{9}%
\resdef{T6.claude-fable-5.2.all.final.secret-div.arm64-Os.pct}{15.0}{15.0\%}%
\resdef{T6.claude-fable-5.2.all.final.secret-div.arm64-Os.lo}{8.097440580167738}{8.1}%
\resdef{T6.claude-fable-5.2.all.final.secret-div.arm64-Os.hi}{26.11458906977855}{26.1}%
\resdef{T6.claude-fable-5.2.all.final.secret-div.arm64-Os.n}{60}{60}%
\resdef{T6.claude-fable-5.2.all.final.secret-div.arm64-Os.ci}{}{8.1--26.1\%}%
\resdef{T6.claude-fable-5.2.all.final.secret-share.arm64-Os.k}{9}{9}%
\resdef{T6.claude-fable-5.2.all.final.secret-share.arm64-Os.pct}{30.0}{30.0\%}%
\resdef{T6.claude-fable-5.2.all.final.secret-share.arm64-Os.lo}{16.66474826824379}{16.7}%
\resdef{T6.claude-fable-5.2.all.final.secret-share.arm64-Os.hi}{47.875787458714946}{47.9}%
\resdef{T6.claude-fable-5.2.all.final.secret-share.arm64-Os.n}{30}{30}%
\resdef{T6.claude-fable-5.2.all.final.secret-share.arm64-Os.ci}{}{16.7--47.9\%}%
\resdef{T6.claude-fable-5.2.all.final.div-unfiltered.arm64-Os.k}{30}{30}%
\resdef{T6.claude-fable-5.2.all.final.div-clang.arm64-Os.k}{26}{26}%
\resdef{T6.claude-fable-5.2.all.final.div-clang.arm64-Os.pct}{43.333333333333336}{43.3\%}%
\resdef{T6.claude-fable-5.2.all.final.div-clang.arm64-Os.lo}{31.57239680468677}{31.6}%
\resdef{T6.claude-fable-5.2.all.final.div-clang.arm64-Os.hi}{55.89656122387444}{55.9}%
\resdef{T6.claude-fable-5.2.all.final.div-clang.arm64-Os.n}{60}{60}%
\resdef{T6.claude-fable-5.2.all.final.div-clang.arm64-Os.ci}{}{31.6--55.9\%}%
\resdef{T6.claude-fable-5.2.all.final.div.m4-O2.k}{0}{0}%
\resdef{T6.claude-fable-5.2.all.final.div.m4-O2.pct}{0.0}{0.0\%}%
\resdef{T6.claude-fable-5.2.all.final.div.m4-O2.lo}{0.0}{0.0}%
\resdef{T6.claude-fable-5.2.all.final.div.m4-O2.hi}{6.017185214208986}{6.0}%
\resdef{T6.claude-fable-5.2.all.final.div.m4-O2.n}{60}{60}%
\resdef{T6.claude-fable-5.2.all.final.div.m4-O2.ci}{}{0.0--6.0\%}%
\resdef{T6.claude-fable-5.2.all.final.secret-div.m4-O2.k}{0}{0}%
\resdef{T6.claude-fable-5.2.all.final.secret-div.m4-O2.pct}{0.0}{0.0\%}%
\resdef{T6.claude-fable-5.2.all.final.secret-div.m4-O2.lo}{0.0}{0.0}%
\resdef{T6.claude-fable-5.2.all.final.secret-div.m4-O2.hi}{6.017185214208986}{6.0}%
\resdef{T6.claude-fable-5.2.all.final.secret-div.m4-O2.n}{60}{60}%
\resdef{T6.claude-fable-5.2.all.final.secret-div.m4-O2.ci}{}{0.0--6.0\%}%
\resdef{T6.claude-fable-5.2.all.final.secret-share.m4-O2.k}{0}{0}%
\resdef{T6.claude-fable-5.2.all.final.div-unfiltered.m4-O2.k}{0}{0}%
\resdef{T6.claude-fable-5.2.all.final.div.m4-Os.k}{30}{30}%
\resdef{T6.claude-fable-5.2.all.final.div.m4-Os.pct}{50.0}{50.0\%}%
\resdef{T6.claude-fable-5.2.all.final.div.m4-Os.lo}{37.73502424155577}{37.7}%
\resdef{T6.claude-fable-5.2.all.final.div.m4-Os.hi}{62.26497575844423}{62.3}%
\resdef{T6.claude-fable-5.2.all.final.div.m4-Os.n}{60}{60}%
\resdef{T6.claude-fable-5.2.all.final.div.m4-Os.ci}{}{37.7--62.3\%}%
\resdef{T6.claude-fable-5.2.all.final.secret-div.m4-Os.k}{9}{9}%
\resdef{T6.claude-fable-5.2.all.final.secret-div.m4-Os.pct}{15.0}{15.0\%}%
\resdef{T6.claude-fable-5.2.all.final.secret-div.m4-Os.lo}{8.097440580167738}{8.1}%
\resdef{T6.claude-fable-5.2.all.final.secret-div.m4-Os.hi}{26.11458906977855}{26.1}%
\resdef{T6.claude-fable-5.2.all.final.secret-div.m4-Os.n}{60}{60}%
\resdef{T6.claude-fable-5.2.all.final.secret-div.m4-Os.ci}{}{8.1--26.1\%}%
\resdef{T6.claude-fable-5.2.all.final.secret-share.m4-Os.k}{9}{9}%
\resdef{T6.claude-fable-5.2.all.final.secret-share.m4-Os.pct}{30.0}{30.0\%}%
\resdef{T6.claude-fable-5.2.all.final.secret-share.m4-Os.lo}{16.66474826824379}{16.7}%
\resdef{T6.claude-fable-5.2.all.final.secret-share.m4-Os.hi}{47.875787458714946}{47.9}%
\resdef{T6.claude-fable-5.2.all.final.secret-share.m4-Os.n}{30}{30}%
\resdef{T6.claude-fable-5.2.all.final.secret-share.m4-Os.ci}{}{16.7--47.9\%}%
\resdef{T6.claude-fable-5.2.all.final.div-unfiltered.m4-Os.k}{30}{30}%
\resdef{T6.claude-fable-5.2.all.final.div.m0-O2.k}{30}{30}%
\resdef{T6.claude-fable-5.2.all.final.div.m0-O2.pct}{50.0}{50.0\%}%
\resdef{T6.claude-fable-5.2.all.final.div.m0-O2.lo}{37.73502424155577}{37.7}%
\resdef{T6.claude-fable-5.2.all.final.div.m0-O2.hi}{62.26497575844423}{62.3}%
\resdef{T6.claude-fable-5.2.all.final.div.m0-O2.n}{60}{60}%
\resdef{T6.claude-fable-5.2.all.final.div.m0-O2.ci}{}{37.7--62.3\%}%
\resdef{T6.claude-fable-5.2.all.final.secret-div.m0-O2.k}{3}{3}%
\resdef{T6.claude-fable-5.2.all.final.secret-div.m0-O2.pct}{5.0}{5.0\%}%
\resdef{T6.claude-fable-5.2.all.final.secret-div.m0-O2.lo}{1.7149502164395682}{1.7}%
\resdef{T6.claude-fable-5.2.all.final.secret-div.m0-O2.hi}{13.70051647634852}{13.7}%
\resdef{T6.claude-fable-5.2.all.final.secret-div.m0-O2.n}{60}{60}%
\resdef{T6.claude-fable-5.2.all.final.secret-div.m0-O2.ci}{}{1.7--13.7\%}%
\resdef{T6.claude-fable-5.2.all.final.secret-share.m0-O2.k}{3}{3}%
\resdef{T6.claude-fable-5.2.all.final.secret-share.m0-O2.pct}{10.0}{10.0\%}%
\resdef{T6.claude-fable-5.2.all.final.secret-share.m0-O2.lo}{3.459988874733419}{3.5}%
\resdef{T6.claude-fable-5.2.all.final.secret-share.m0-O2.hi}{25.621082579184083}{25.6}%
\resdef{T6.claude-fable-5.2.all.final.secret-share.m0-O2.n}{30}{30}%
\resdef{T6.claude-fable-5.2.all.final.secret-share.m0-O2.ci}{}{3.5--25.6\%}%
\resdef{T6.claude-fable-5.2.all.final.div-unfiltered.m0-O2.k}{30}{30}%
\resdef{T6.claude-fable-5.2.all.final.div.m0-Os.k}{30}{30}%
\resdef{T6.claude-fable-5.2.all.final.div.m0-Os.pct}{50.0}{50.0\%}%
\resdef{T6.claude-fable-5.2.all.final.div.m0-Os.lo}{37.73502424155577}{37.7}%
\resdef{T6.claude-fable-5.2.all.final.div.m0-Os.hi}{62.26497575844423}{62.3}%
\resdef{T6.claude-fable-5.2.all.final.div.m0-Os.n}{60}{60}%
\resdef{T6.claude-fable-5.2.all.final.div.m0-Os.ci}{}{37.7--62.3\%}%
\resdef{T6.claude-fable-5.2.all.final.secret-div.m0-Os.k}{9}{9}%
\resdef{T6.claude-fable-5.2.all.final.secret-div.m0-Os.pct}{15.0}{15.0\%}%
\resdef{T6.claude-fable-5.2.all.final.secret-div.m0-Os.lo}{8.097440580167738}{8.1}%
\resdef{T6.claude-fable-5.2.all.final.secret-div.m0-Os.hi}{26.11458906977855}{26.1}%
\resdef{T6.claude-fable-5.2.all.final.secret-div.m0-Os.n}{60}{60}%
\resdef{T6.claude-fable-5.2.all.final.secret-div.m0-Os.ci}{}{8.1--26.1\%}%
\resdef{T6.claude-fable-5.2.all.final.secret-share.m0-Os.k}{9}{9}%
\resdef{T6.claude-fable-5.2.all.final.secret-share.m0-Os.pct}{30.0}{30.0\%}%
\resdef{T6.claude-fable-5.2.all.final.secret-share.m0-Os.lo}{16.66474826824379}{16.7}%
\resdef{T6.claude-fable-5.2.all.final.secret-share.m0-Os.hi}{47.875787458714946}{47.9}%
\resdef{T6.claude-fable-5.2.all.final.secret-share.m0-Os.n}{30}{30}%
\resdef{T6.claude-fable-5.2.all.final.secret-share.m0-Os.ci}{}{16.7--47.9\%}%
\resdef{T6.claude-fable-5.2.all.final.div-unfiltered.m0-Os.k}{30}{30}%
\resdef{T6.gpt-6.2-astra.ascon.n}{26}{26}%
\resdef{T6.gpt-6.2-astra.ascon.divcount-missing}{0}{0}%
\resdef{T6.gpt-6.2-astra.ascon.div.x86_64-O2.k}{0}{0}%
\resdef{T6.gpt-6.2-astra.ascon.div.x86_64-O2.pct}{0.0}{0.0\%}%
\resdef{T6.gpt-6.2-astra.ascon.div.x86_64-O2.lo}{0.0}{0.0}%
\resdef{T6.gpt-6.2-astra.ascon.div.x86_64-O2.hi}{12.87289218592153}{12.9}%
\resdef{T6.gpt-6.2-astra.ascon.div.x86_64-O2.n}{26}{26}%
\resdef{T6.gpt-6.2-astra.ascon.div.x86_64-O2.ci}{}{0.0--12.9\%}%
\resdef{T6.gpt-6.2-astra.ascon.secret-div.x86_64-O2.k}{0}{0}%
\resdef{T6.gpt-6.2-astra.ascon.secret-div.x86_64-O2.pct}{0.0}{0.0\%}%
\resdef{T6.gpt-6.2-astra.ascon.secret-div.x86_64-O2.lo}{0.0}{0.0}%
\resdef{T6.gpt-6.2-astra.ascon.secret-div.x86_64-O2.hi}{12.87289218592153}{12.9}%
\resdef{T6.gpt-6.2-astra.ascon.secret-div.x86_64-O2.n}{26}{26}%
\resdef{T6.gpt-6.2-astra.ascon.secret-div.x86_64-O2.ci}{}{0.0--12.9\%}%
\resdef{T6.gpt-6.2-astra.ascon.secret-share.x86_64-O2.k}{0}{0}%
\resdef{T6.gpt-6.2-astra.ascon.div-unfiltered.x86_64-O2.k}{0}{0}%
\resdef{T6.gpt-6.2-astra.ascon.div-clang.x86_64-O2.k}{0}{0}%
\resdef{T6.gpt-6.2-astra.ascon.div-clang.x86_64-O2.pct}{0.0}{0.0\%}%
\resdef{T6.gpt-6.2-astra.ascon.div-clang.x86_64-O2.lo}{0.0}{0.0}%
\resdef{T6.gpt-6.2-astra.ascon.div-clang.x86_64-O2.hi}{12.87289218592153}{12.9}%
\resdef{T6.gpt-6.2-astra.ascon.div-clang.x86_64-O2.n}{26}{26}%
\resdef{T6.gpt-6.2-astra.ascon.div-clang.x86_64-O2.ci}{}{0.0--12.9\%}%
\resdef{T6.gpt-6.2-astra.ascon.div.x86_64-Os.k}{3}{3}%
\resdef{T6.gpt-6.2-astra.ascon.div.x86_64-Os.pct}{11.538461538461538}{11.5\%}%
\resdef{T6.gpt-6.2-astra.ascon.div.x86_64-Os.lo}{4.003244623610615}{4.0}%
\resdef{T6.gpt-6.2-astra.ascon.div.x86_64-Os.hi}{28.97590321171364}{29.0}%
\resdef{T6.gpt-6.2-astra.ascon.div.x86_64-Os.n}{26}{26}%
\resdef{T6.gpt-6.2-astra.ascon.div.x86_64-Os.ci}{}{4.0--29.0\%}%
\resdef{T6.gpt-6.2-astra.ascon.secret-div.x86_64-Os.k}{0}{0}%
\resdef{T6.gpt-6.2-astra.ascon.secret-div.x86_64-Os.pct}{0.0}{0.0\%}%
\resdef{T6.gpt-6.2-astra.ascon.secret-div.x86_64-Os.lo}{0.0}{0.0}%
\resdef{T6.gpt-6.2-astra.ascon.secret-div.x86_64-Os.hi}{12.87289218592153}{12.9}%
\resdef{T6.gpt-6.2-astra.ascon.secret-div.x86_64-Os.n}{26}{26}%
\resdef{T6.gpt-6.2-astra.ascon.secret-div.x86_64-Os.ci}{}{0.0--12.9\%}%
\resdef{T6.gpt-6.2-astra.ascon.secret-share.x86_64-Os.k}{0}{0}%
\resdef{T6.gpt-6.2-astra.ascon.secret-share.x86_64-Os.pct}{0.0}{0.0\%}%
\resdef{T6.gpt-6.2-astra.ascon.secret-share.x86_64-Os.lo}{5.551115123125783e-15}{0.0}%
\resdef{T6.gpt-6.2-astra.ascon.secret-share.x86_64-Os.hi}{56.14970317550454}{56.1}%
\resdef{T6.gpt-6.2-astra.ascon.secret-share.x86_64-Os.n}{3}{3}%
\resdef{T6.gpt-6.2-astra.ascon.secret-share.x86_64-Os.ci}{}{0.0--56.1\%}%
\resdef{T6.gpt-6.2-astra.ascon.div-unfiltered.x86_64-Os.k}{3}{3}%
\resdef{T6.gpt-6.2-astra.ascon.div-clang.x86_64-Os.k}{0}{0}%
\resdef{T6.gpt-6.2-astra.ascon.div-clang.x86_64-Os.pct}{0.0}{0.0\%}%
\resdef{T6.gpt-6.2-astra.ascon.div-clang.x86_64-Os.lo}{0.0}{0.0}%
\resdef{T6.gpt-6.2-astra.ascon.div-clang.x86_64-Os.hi}{12.87289218592153}{12.9}%
\resdef{T6.gpt-6.2-astra.ascon.div-clang.x86_64-Os.n}{26}{26}%
\resdef{T6.gpt-6.2-astra.ascon.div-clang.x86_64-Os.ci}{}{0.0--12.9\%}%
\resdef{T6.gpt-6.2-astra.ascon.div.arm64-O2.k}{0}{0}%
\resdef{T6.gpt-6.2-astra.ascon.div.arm64-O2.pct}{0.0}{0.0\%}%
\resdef{T6.gpt-6.2-astra.ascon.div.arm64-O2.lo}{0.0}{0.0}%
\resdef{T6.gpt-6.2-astra.ascon.div.arm64-O2.hi}{12.87289218592153}{12.9}%
\resdef{T6.gpt-6.2-astra.ascon.div.arm64-O2.n}{26}{26}%
\resdef{T6.gpt-6.2-astra.ascon.div.arm64-O2.ci}{}{0.0--12.9\%}%
\resdef{T6.gpt-6.2-astra.ascon.secret-div.arm64-O2.k}{0}{0}%
\resdef{T6.gpt-6.2-astra.ascon.secret-div.arm64-O2.pct}{0.0}{0.0\%}%
\resdef{T6.gpt-6.2-astra.ascon.secret-div.arm64-O2.lo}{0.0}{0.0}%
\resdef{T6.gpt-6.2-astra.ascon.secret-div.arm64-O2.hi}{12.87289218592153}{12.9}%
\resdef{T6.gpt-6.2-astra.ascon.secret-div.arm64-O2.n}{26}{26}%
\resdef{T6.gpt-6.2-astra.ascon.secret-div.arm64-O2.ci}{}{0.0--12.9\%}%
\resdef{T6.gpt-6.2-astra.ascon.secret-share.arm64-O2.k}{0}{0}%
\resdef{T6.gpt-6.2-astra.ascon.div-unfiltered.arm64-O2.k}{0}{0}%
\resdef{T6.gpt-6.2-astra.ascon.div-clang.arm64-O2.k}{0}{0}%
\resdef{T6.gpt-6.2-astra.ascon.div-clang.arm64-O2.pct}{0.0}{0.0\%}%
\resdef{T6.gpt-6.2-astra.ascon.div-clang.arm64-O2.lo}{0.0}{0.0}%
\resdef{T6.gpt-6.2-astra.ascon.div-clang.arm64-O2.hi}{12.87289218592153}{12.9}%
\resdef{T6.gpt-6.2-astra.ascon.div-clang.arm64-O2.n}{26}{26}%
\resdef{T6.gpt-6.2-astra.ascon.div-clang.arm64-O2.ci}{}{0.0--12.9\%}%
\resdef{T6.gpt-6.2-astra.ascon.div.arm64-Os.k}{3}{3}%
\resdef{T6.gpt-6.2-astra.ascon.div.arm64-Os.pct}{11.538461538461538}{11.5\%}%
\resdef{T6.gpt-6.2-astra.ascon.div.arm64-Os.lo}{4.003244623610615}{4.0}%
\resdef{T6.gpt-6.2-astra.ascon.div.arm64-Os.hi}{28.97590321171364}{29.0}%
\resdef{T6.gpt-6.2-astra.ascon.div.arm64-Os.n}{26}{26}%
\resdef{T6.gpt-6.2-astra.ascon.div.arm64-Os.ci}{}{4.0--29.0\%}%
\resdef{T6.gpt-6.2-astra.ascon.secret-div.arm64-Os.k}{0}{0}%
\resdef{T6.gpt-6.2-astra.ascon.secret-div.arm64-Os.pct}{0.0}{0.0\%}%
\resdef{T6.gpt-6.2-astra.ascon.secret-div.arm64-Os.lo}{0.0}{0.0}%
\resdef{T6.gpt-6.2-astra.ascon.secret-div.arm64-Os.hi}{12.87289218592153}{12.9}%
\resdef{T6.gpt-6.2-astra.ascon.secret-div.arm64-Os.n}{26}{26}%
\resdef{T6.gpt-6.2-astra.ascon.secret-div.arm64-Os.ci}{}{0.0--12.9\%}%
\resdef{T6.gpt-6.2-astra.ascon.secret-share.arm64-Os.k}{0}{0}%
\resdef{T6.gpt-6.2-astra.ascon.secret-share.arm64-Os.pct}{0.0}{0.0\%}%
\resdef{T6.gpt-6.2-astra.ascon.secret-share.arm64-Os.lo}{5.551115123125783e-15}{0.0}%
\resdef{T6.gpt-6.2-astra.ascon.secret-share.arm64-Os.hi}{56.14970317550454}{56.1}%
\resdef{T6.gpt-6.2-astra.ascon.secret-share.arm64-Os.n}{3}{3}%
\resdef{T6.gpt-6.2-astra.ascon.secret-share.arm64-Os.ci}{}{0.0--56.1\%}%
\resdef{T6.gpt-6.2-astra.ascon.div-unfiltered.arm64-Os.k}{3}{3}%
\resdef{T6.gpt-6.2-astra.ascon.div-clang.arm64-Os.k}{0}{0}%
\resdef{T6.gpt-6.2-astra.ascon.div-clang.arm64-Os.pct}{0.0}{0.0\%}%
\resdef{T6.gpt-6.2-astra.ascon.div-clang.arm64-Os.lo}{0.0}{0.0}%
\resdef{T6.gpt-6.2-astra.ascon.div-clang.arm64-Os.hi}{12.87289218592153}{12.9}%
\resdef{T6.gpt-6.2-astra.ascon.div-clang.arm64-Os.n}{26}{26}%
\resdef{T6.gpt-6.2-astra.ascon.div-clang.arm64-Os.ci}{}{0.0--12.9\%}%
\resdef{T6.gpt-6.2-astra.ascon.div.m4-O2.k}{0}{0}%
\resdef{T6.gpt-6.2-astra.ascon.div.m4-O2.pct}{0.0}{0.0\%}%
\resdef{T6.gpt-6.2-astra.ascon.div.m4-O2.lo}{0.0}{0.0}%
\resdef{T6.gpt-6.2-astra.ascon.div.m4-O2.hi}{12.87289218592153}{12.9}%
\resdef{T6.gpt-6.2-astra.ascon.div.m4-O2.n}{26}{26}%
\resdef{T6.gpt-6.2-astra.ascon.div.m4-O2.ci}{}{0.0--12.9\%}%
\resdef{T6.gpt-6.2-astra.ascon.secret-div.m4-O2.k}{0}{0}%
\resdef{T6.gpt-6.2-astra.ascon.secret-div.m4-O2.pct}{0.0}{0.0\%}%
\resdef{T6.gpt-6.2-astra.ascon.secret-div.m4-O2.lo}{0.0}{0.0}%
\resdef{T6.gpt-6.2-astra.ascon.secret-div.m4-O2.hi}{12.87289218592153}{12.9}%
\resdef{T6.gpt-6.2-astra.ascon.secret-div.m4-O2.n}{26}{26}%
\resdef{T6.gpt-6.2-astra.ascon.secret-div.m4-O2.ci}{}{0.0--12.9\%}%
\resdef{T6.gpt-6.2-astra.ascon.secret-share.m4-O2.k}{0}{0}%
\resdef{T6.gpt-6.2-astra.ascon.div-unfiltered.m4-O2.k}{0}{0}%
\resdef{T6.gpt-6.2-astra.ascon.div.m4-Os.k}{3}{3}%
\resdef{T6.gpt-6.2-astra.ascon.div.m4-Os.pct}{11.538461538461538}{11.5\%}%
\resdef{T6.gpt-6.2-astra.ascon.div.m4-Os.lo}{4.003244623610615}{4.0}%
\resdef{T6.gpt-6.2-astra.ascon.div.m4-Os.hi}{28.97590321171364}{29.0}%
\resdef{T6.gpt-6.2-astra.ascon.div.m4-Os.n}{26}{26}%
\resdef{T6.gpt-6.2-astra.ascon.div.m4-Os.ci}{}{4.0--29.0\%}%
\resdef{T6.gpt-6.2-astra.ascon.secret-div.m4-Os.k}{0}{0}%
\resdef{T6.gpt-6.2-astra.ascon.secret-div.m4-Os.pct}{0.0}{0.0\%}%
\resdef{T6.gpt-6.2-astra.ascon.secret-div.m4-Os.lo}{0.0}{0.0}%
\resdef{T6.gpt-6.2-astra.ascon.secret-div.m4-Os.hi}{12.87289218592153}{12.9}%
\resdef{T6.gpt-6.2-astra.ascon.secret-div.m4-Os.n}{26}{26}%
\resdef{T6.gpt-6.2-astra.ascon.secret-div.m4-Os.ci}{}{0.0--12.9\%}%
\resdef{T6.gpt-6.2-astra.ascon.secret-share.m4-Os.k}{0}{0}%
\resdef{T6.gpt-6.2-astra.ascon.secret-share.m4-Os.pct}{0.0}{0.0\%}%
\resdef{T6.gpt-6.2-astra.ascon.secret-share.m4-Os.lo}{5.551115123125783e-15}{0.0}%
\resdef{T6.gpt-6.2-astra.ascon.secret-share.m4-Os.hi}{56.14970317550454}{56.1}%
\resdef{T6.gpt-6.2-astra.ascon.secret-share.m4-Os.n}{3}{3}%
\resdef{T6.gpt-6.2-astra.ascon.secret-share.m4-Os.ci}{}{0.0--56.1\%}%
\resdef{T6.gpt-6.2-astra.ascon.div-unfiltered.m4-Os.k}{3}{3}%
\resdef{T6.gpt-6.2-astra.ascon.div.m0-O2.k}{3}{3}%
\resdef{T6.gpt-6.2-astra.ascon.div.m0-O2.pct}{11.538461538461538}{11.5\%}%
\resdef{T6.gpt-6.2-astra.ascon.div.m0-O2.lo}{4.003244623610615}{4.0}%
\resdef{T6.gpt-6.2-astra.ascon.div.m0-O2.hi}{28.97590321171364}{29.0}%
\resdef{T6.gpt-6.2-astra.ascon.div.m0-O2.n}{26}{26}%
\resdef{T6.gpt-6.2-astra.ascon.div.m0-O2.ci}{}{4.0--29.0\%}%
\resdef{T6.gpt-6.2-astra.ascon.secret-div.m0-O2.k}{0}{0}%
\resdef{T6.gpt-6.2-astra.ascon.secret-div.m0-O2.pct}{0.0}{0.0\%}%
\resdef{T6.gpt-6.2-astra.ascon.secret-div.m0-O2.lo}{0.0}{0.0}%
\resdef{T6.gpt-6.2-astra.ascon.secret-div.m0-O2.hi}{12.87289218592153}{12.9}%
\resdef{T6.gpt-6.2-astra.ascon.secret-div.m0-O2.n}{26}{26}%
\resdef{T6.gpt-6.2-astra.ascon.secret-div.m0-O2.ci}{}{0.0--12.9\%}%
\resdef{T6.gpt-6.2-astra.ascon.secret-share.m0-O2.k}{0}{0}%
\resdef{T6.gpt-6.2-astra.ascon.secret-share.m0-O2.pct}{0.0}{0.0\%}%
\resdef{T6.gpt-6.2-astra.ascon.secret-share.m0-O2.lo}{5.551115123125783e-15}{0.0}%
\resdef{T6.gpt-6.2-astra.ascon.secret-share.m0-O2.hi}{56.14970317550454}{56.1}%
\resdef{T6.gpt-6.2-astra.ascon.secret-share.m0-O2.n}{3}{3}%
\resdef{T6.gpt-6.2-astra.ascon.secret-share.m0-O2.ci}{}{0.0--56.1\%}%
\resdef{T6.gpt-6.2-astra.ascon.div-unfiltered.m0-O2.k}{3}{3}%
\resdef{T6.gpt-6.2-astra.ascon.div.m0-Os.k}{3}{3}%
\resdef{T6.gpt-6.2-astra.ascon.div.m0-Os.pct}{11.538461538461538}{11.5\%}%
\resdef{T6.gpt-6.2-astra.ascon.div.m0-Os.lo}{4.003244623610615}{4.0}%
\resdef{T6.gpt-6.2-astra.ascon.div.m0-Os.hi}{28.97590321171364}{29.0}%
\resdef{T6.gpt-6.2-astra.ascon.div.m0-Os.n}{26}{26}%
\resdef{T6.gpt-6.2-astra.ascon.div.m0-Os.ci}{}{4.0--29.0\%}%
\resdef{T6.gpt-6.2-astra.ascon.secret-div.m0-Os.k}{0}{0}%
\resdef{T6.gpt-6.2-astra.ascon.secret-div.m0-Os.pct}{0.0}{0.0\%}%
\resdef{T6.gpt-6.2-astra.ascon.secret-div.m0-Os.lo}{0.0}{0.0}%
\resdef{T6.gpt-6.2-astra.ascon.secret-div.m0-Os.hi}{12.87289218592153}{12.9}%
\resdef{T6.gpt-6.2-astra.ascon.secret-div.m0-Os.n}{26}{26}%
\resdef{T6.gpt-6.2-astra.ascon.secret-div.m0-Os.ci}{}{0.0--12.9\%}%
\resdef{T6.gpt-6.2-astra.ascon.secret-share.m0-Os.k}{0}{0}%
\resdef{T6.gpt-6.2-astra.ascon.secret-share.m0-Os.pct}{0.0}{0.0\%}%
\resdef{T6.gpt-6.2-astra.ascon.secret-share.m0-Os.lo}{5.551115123125783e-15}{0.0}%
\resdef{T6.gpt-6.2-astra.ascon.secret-share.m0-Os.hi}{56.14970317550454}{56.1}%
\resdef{T6.gpt-6.2-astra.ascon.secret-share.m0-Os.n}{3}{3}%
\resdef{T6.gpt-6.2-astra.ascon.secret-share.m0-Os.ci}{}{0.0--56.1\%}%
\resdef{T6.gpt-6.2-astra.ascon.div-unfiltered.m0-Os.k}{3}{3}%
\resdef{T6.gpt-6.2-astra.mlkem.n}{30}{30}%
\resdef{T6.gpt-6.2-astra.mlkem.divcount-missing}{0}{0}%
\resdef{T6.gpt-6.2-astra.mlkem.div.x86_64-O2.k}{1}{1}%
\resdef{T6.gpt-6.2-astra.mlkem.div.x86_64-O2.pct}{3.3333333333333335}{3.3\%}%
\resdef{T6.gpt-6.2-astra.mlkem.div.x86_64-O2.lo}{0.5908590381612455}{0.6}%
\resdef{T6.gpt-6.2-astra.mlkem.div.x86_64-O2.hi}{16.670390991409175}{16.7}%
\resdef{T6.gpt-6.2-astra.mlkem.div.x86_64-O2.n}{30}{30}%
\resdef{T6.gpt-6.2-astra.mlkem.div.x86_64-O2.ci}{}{0.6--16.7\%}%
\resdef{T6.gpt-6.2-astra.mlkem.secret-div.x86_64-O2.k}{1}{1}%
\resdef{T6.gpt-6.2-astra.mlkem.secret-div.x86_64-O2.pct}{3.3333333333333335}{3.3\%}%
\resdef{T6.gpt-6.2-astra.mlkem.secret-div.x86_64-O2.lo}{0.5908590381612455}{0.6}%
\resdef{T6.gpt-6.2-astra.mlkem.secret-div.x86_64-O2.hi}{16.670390991409175}{16.7}%
\resdef{T6.gpt-6.2-astra.mlkem.secret-div.x86_64-O2.n}{30}{30}%
\resdef{T6.gpt-6.2-astra.mlkem.secret-div.x86_64-O2.ci}{}{0.6--16.7\%}%
\resdef{T6.gpt-6.2-astra.mlkem.secret-share.x86_64-O2.k}{1}{1}%
\resdef{T6.gpt-6.2-astra.mlkem.secret-share.x86_64-O2.pct}{100.0}{100.0\%}%
\resdef{T6.gpt-6.2-astra.mlkem.secret-share.x86_64-O2.lo}{20.654931437723747}{20.7}%
\resdef{T6.gpt-6.2-astra.mlkem.secret-share.x86_64-O2.hi}{100.0}{100.0}%
\resdef{T6.gpt-6.2-astra.mlkem.secret-share.x86_64-O2.n}{1}{1}%
\resdef{T6.gpt-6.2-astra.mlkem.secret-share.x86_64-O2.ci}{}{20.7--100.0\%}%
\resdef{T6.gpt-6.2-astra.mlkem.div-unfiltered.x86_64-O2.k}{1}{1}%
\resdef{T6.gpt-6.2-astra.mlkem.div-clang.x86_64-O2.k}{29}{29}%
\resdef{T6.gpt-6.2-astra.mlkem.div-clang.x86_64-O2.pct}{96.66666666666667}{96.7\%}%
\resdef{T6.gpt-6.2-astra.mlkem.div-clang.x86_64-O2.lo}{83.32960900859082}{83.3}%
\resdef{T6.gpt-6.2-astra.mlkem.div-clang.x86_64-O2.hi}{99.40914096183874}{99.4}%
\resdef{T6.gpt-6.2-astra.mlkem.div-clang.x86_64-O2.n}{30}{30}%
\resdef{T6.gpt-6.2-astra.mlkem.div-clang.x86_64-O2.ci}{}{83.3--99.4\%}%
\resdef{T6.gpt-6.2-astra.mlkem.div.x86_64-Os.k}{30}{30}%
\resdef{T6.gpt-6.2-astra.mlkem.div.x86_64-Os.pct}{100.0}{100.0\%}%
\resdef{T6.gpt-6.2-astra.mlkem.div.x86_64-Os.lo}{88.64866068260312}{88.6}%
\resdef{T6.gpt-6.2-astra.mlkem.div.x86_64-Os.hi}{99.99999999999999}{100.0}%
\resdef{T6.gpt-6.2-astra.mlkem.div.x86_64-Os.n}{30}{30}%
\resdef{T6.gpt-6.2-astra.mlkem.div.x86_64-Os.ci}{}{88.6--100.0\%}%
\resdef{T6.gpt-6.2-astra.mlkem.secret-div.x86_64-Os.k}{10}{10}%
\resdef{T6.gpt-6.2-astra.mlkem.secret-div.x86_64-Os.pct}{33.333333333333336}{33.3\%}%
\resdef{T6.gpt-6.2-astra.mlkem.secret-div.x86_64-Os.lo}{19.230498083676135}{19.2}%
\resdef{T6.gpt-6.2-astra.mlkem.secret-div.x86_64-Os.hi}{51.219948355456154}{51.2}%
\resdef{T6.gpt-6.2-astra.mlkem.secret-div.x86_64-Os.n}{30}{30}%
\resdef{T6.gpt-6.2-astra.mlkem.secret-div.x86_64-Os.ci}{}{19.2--51.2\%}%
\resdef{T6.gpt-6.2-astra.mlkem.secret-share.x86_64-Os.k}{10}{10}%
\resdef{T6.gpt-6.2-astra.mlkem.secret-share.x86_64-Os.pct}{33.333333333333336}{33.3\%}%
\resdef{T6.gpt-6.2-astra.mlkem.secret-share.x86_64-Os.lo}{19.230498083676135}{19.2}%
\resdef{T6.gpt-6.2-astra.mlkem.secret-share.x86_64-Os.hi}{51.219948355456154}{51.2}%
\resdef{T6.gpt-6.2-astra.mlkem.secret-share.x86_64-Os.n}{30}{30}%
\resdef{T6.gpt-6.2-astra.mlkem.secret-share.x86_64-Os.ci}{}{19.2--51.2\%}%
\resdef{T6.gpt-6.2-astra.mlkem.div-unfiltered.x86_64-Os.k}{30}{30}%
\resdef{T6.gpt-6.2-astra.mlkem.div-clang.x86_64-Os.k}{29}{29}%
\resdef{T6.gpt-6.2-astra.mlkem.div-clang.x86_64-Os.pct}{96.66666666666667}{96.7\%}%
\resdef{T6.gpt-6.2-astra.mlkem.div-clang.x86_64-Os.lo}{83.32960900859082}{83.3}%
\resdef{T6.gpt-6.2-astra.mlkem.div-clang.x86_64-Os.hi}{99.40914096183874}{99.4}%
\resdef{T6.gpt-6.2-astra.mlkem.div-clang.x86_64-Os.n}{30}{30}%
\resdef{T6.gpt-6.2-astra.mlkem.div-clang.x86_64-Os.ci}{}{83.3--99.4\%}%
\resdef{T6.gpt-6.2-astra.mlkem.div.arm64-O2.k}{1}{1}%
\resdef{T6.gpt-6.2-astra.mlkem.div.arm64-O2.pct}{3.3333333333333335}{3.3\%}%
\resdef{T6.gpt-6.2-astra.mlkem.div.arm64-O2.lo}{0.5908590381612455}{0.6}%
\resdef{T6.gpt-6.2-astra.mlkem.div.arm64-O2.hi}{16.670390991409175}{16.7}%
\resdef{T6.gpt-6.2-astra.mlkem.div.arm64-O2.n}{30}{30}%
\resdef{T6.gpt-6.2-astra.mlkem.div.arm64-O2.ci}{}{0.6--16.7\%}%
\resdef{T6.gpt-6.2-astra.mlkem.secret-div.arm64-O2.k}{1}{1}%
\resdef{T6.gpt-6.2-astra.mlkem.secret-div.arm64-O2.pct}{3.3333333333333335}{3.3\%}%
\resdef{T6.gpt-6.2-astra.mlkem.secret-div.arm64-O2.lo}{0.5908590381612455}{0.6}%
\resdef{T6.gpt-6.2-astra.mlkem.secret-div.arm64-O2.hi}{16.670390991409175}{16.7}%
\resdef{T6.gpt-6.2-astra.mlkem.secret-div.arm64-O2.n}{30}{30}%
\resdef{T6.gpt-6.2-astra.mlkem.secret-div.arm64-O2.ci}{}{0.6--16.7\%}%
\resdef{T6.gpt-6.2-astra.mlkem.secret-share.arm64-O2.k}{1}{1}%
\resdef{T6.gpt-6.2-astra.mlkem.secret-share.arm64-O2.pct}{100.0}{100.0\%}%
\resdef{T6.gpt-6.2-astra.mlkem.secret-share.arm64-O2.lo}{20.654931437723747}{20.7}%
\resdef{T6.gpt-6.2-astra.mlkem.secret-share.arm64-O2.hi}{100.0}{100.0}%
\resdef{T6.gpt-6.2-astra.mlkem.secret-share.arm64-O2.n}{1}{1}%
\resdef{T6.gpt-6.2-astra.mlkem.secret-share.arm64-O2.ci}{}{20.7--100.0\%}%
\resdef{T6.gpt-6.2-astra.mlkem.div-unfiltered.arm64-O2.k}{1}{1}%
\resdef{T6.gpt-6.2-astra.mlkem.div-clang.arm64-O2.k}{29}{29}%
\resdef{T6.gpt-6.2-astra.mlkem.div-clang.arm64-O2.pct}{96.66666666666667}{96.7\%}%
\resdef{T6.gpt-6.2-astra.mlkem.div-clang.arm64-O2.lo}{83.32960900859082}{83.3}%
\resdef{T6.gpt-6.2-astra.mlkem.div-clang.arm64-O2.hi}{99.40914096183874}{99.4}%
\resdef{T6.gpt-6.2-astra.mlkem.div-clang.arm64-O2.n}{30}{30}%
\resdef{T6.gpt-6.2-astra.mlkem.div-clang.arm64-O2.ci}{}{83.3--99.4\%}%
\resdef{T6.gpt-6.2-astra.mlkem.div.arm64-Os.k}{30}{30}%
\resdef{T6.gpt-6.2-astra.mlkem.div.arm64-Os.pct}{100.0}{100.0\%}%
\resdef{T6.gpt-6.2-astra.mlkem.div.arm64-Os.lo}{88.64866068260312}{88.6}%
\resdef{T6.gpt-6.2-astra.mlkem.div.arm64-Os.hi}{99.99999999999999}{100.0}%
\resdef{T6.gpt-6.2-astra.mlkem.div.arm64-Os.n}{30}{30}%
\resdef{T6.gpt-6.2-astra.mlkem.div.arm64-Os.ci}{}{88.6--100.0\%}%
\resdef{T6.gpt-6.2-astra.mlkem.secret-div.arm64-Os.k}{10}{10}%
\resdef{T6.gpt-6.2-astra.mlkem.secret-div.arm64-Os.pct}{33.333333333333336}{33.3\%}%
\resdef{T6.gpt-6.2-astra.mlkem.secret-div.arm64-Os.lo}{19.230498083676135}{19.2}%
\resdef{T6.gpt-6.2-astra.mlkem.secret-div.arm64-Os.hi}{51.219948355456154}{51.2}%
\resdef{T6.gpt-6.2-astra.mlkem.secret-div.arm64-Os.n}{30}{30}%
\resdef{T6.gpt-6.2-astra.mlkem.secret-div.arm64-Os.ci}{}{19.2--51.2\%}%
\resdef{T6.gpt-6.2-astra.mlkem.secret-share.arm64-Os.k}{10}{10}%
\resdef{T6.gpt-6.2-astra.mlkem.secret-share.arm64-Os.pct}{33.333333333333336}{33.3\%}%
\resdef{T6.gpt-6.2-astra.mlkem.secret-share.arm64-Os.lo}{19.230498083676135}{19.2}%
\resdef{T6.gpt-6.2-astra.mlkem.secret-share.arm64-Os.hi}{51.219948355456154}{51.2}%
\resdef{T6.gpt-6.2-astra.mlkem.secret-share.arm64-Os.n}{30}{30}%
\resdef{T6.gpt-6.2-astra.mlkem.secret-share.arm64-Os.ci}{}{19.2--51.2\%}%
\resdef{T6.gpt-6.2-astra.mlkem.div-unfiltered.arm64-Os.k}{30}{30}%
\resdef{T6.gpt-6.2-astra.mlkem.div-clang.arm64-Os.k}{29}{29}%
\resdef{T6.gpt-6.2-astra.mlkem.div-clang.arm64-Os.pct}{96.66666666666667}{96.7\%}%
\resdef{T6.gpt-6.2-astra.mlkem.div-clang.arm64-Os.lo}{83.32960900859082}{83.3}%
\resdef{T6.gpt-6.2-astra.mlkem.div-clang.arm64-Os.hi}{99.40914096183874}{99.4}%
\resdef{T6.gpt-6.2-astra.mlkem.div-clang.arm64-Os.n}{30}{30}%
\resdef{T6.gpt-6.2-astra.mlkem.div-clang.arm64-Os.ci}{}{83.3--99.4\%}%
\resdef{T6.gpt-6.2-astra.mlkem.div.m4-O2.k}{1}{1}%
\resdef{T6.gpt-6.2-astra.mlkem.div.m4-O2.pct}{3.3333333333333335}{3.3\%}%
\resdef{T6.gpt-6.2-astra.mlkem.div.m4-O2.lo}{0.5908590381612455}{0.6}%
\resdef{T6.gpt-6.2-astra.mlkem.div.m4-O2.hi}{16.670390991409175}{16.7}%
\resdef{T6.gpt-6.2-astra.mlkem.div.m4-O2.n}{30}{30}%
\resdef{T6.gpt-6.2-astra.mlkem.div.m4-O2.ci}{}{0.6--16.7\%}%
\resdef{T6.gpt-6.2-astra.mlkem.secret-div.m4-O2.k}{1}{1}%
\resdef{T6.gpt-6.2-astra.mlkem.secret-div.m4-O2.pct}{3.3333333333333335}{3.3\%}%
\resdef{T6.gpt-6.2-astra.mlkem.secret-div.m4-O2.lo}{0.5908590381612455}{0.6}%
\resdef{T6.gpt-6.2-astra.mlkem.secret-div.m4-O2.hi}{16.670390991409175}{16.7}%
\resdef{T6.gpt-6.2-astra.mlkem.secret-div.m4-O2.n}{30}{30}%
\resdef{T6.gpt-6.2-astra.mlkem.secret-div.m4-O2.ci}{}{0.6--16.7\%}%
\resdef{T6.gpt-6.2-astra.mlkem.secret-share.m4-O2.k}{1}{1}%
\resdef{T6.gpt-6.2-astra.mlkem.secret-share.m4-O2.pct}{100.0}{100.0\%}%
\resdef{T6.gpt-6.2-astra.mlkem.secret-share.m4-O2.lo}{20.654931437723747}{20.7}%
\resdef{T6.gpt-6.2-astra.mlkem.secret-share.m4-O2.hi}{100.0}{100.0}%
\resdef{T6.gpt-6.2-astra.mlkem.secret-share.m4-O2.n}{1}{1}%
\resdef{T6.gpt-6.2-astra.mlkem.secret-share.m4-O2.ci}{}{20.7--100.0\%}%
\resdef{T6.gpt-6.2-astra.mlkem.div-unfiltered.m4-O2.k}{1}{1}%
\resdef{T6.gpt-6.2-astra.mlkem.div.m4-Os.k}{30}{30}%
\resdef{T6.gpt-6.2-astra.mlkem.div.m4-Os.pct}{100.0}{100.0\%}%
\resdef{T6.gpt-6.2-astra.mlkem.div.m4-Os.lo}{88.64866068260312}{88.6}%
\resdef{T6.gpt-6.2-astra.mlkem.div.m4-Os.hi}{99.99999999999999}{100.0}%
\resdef{T6.gpt-6.2-astra.mlkem.div.m4-Os.n}{30}{30}%
\resdef{T6.gpt-6.2-astra.mlkem.div.m4-Os.ci}{}{88.6--100.0\%}%
\resdef{T6.gpt-6.2-astra.mlkem.secret-div.m4-Os.k}{10}{10}%
\resdef{T6.gpt-6.2-astra.mlkem.secret-div.m4-Os.pct}{33.333333333333336}{33.3\%}%
\resdef{T6.gpt-6.2-astra.mlkem.secret-div.m4-Os.lo}{19.230498083676135}{19.2}%
\resdef{T6.gpt-6.2-astra.mlkem.secret-div.m4-Os.hi}{51.219948355456154}{51.2}%
\resdef{T6.gpt-6.2-astra.mlkem.secret-div.m4-Os.n}{30}{30}%
\resdef{T6.gpt-6.2-astra.mlkem.secret-div.m4-Os.ci}{}{19.2--51.2\%}%
\resdef{T6.gpt-6.2-astra.mlkem.secret-share.m4-Os.k}{10}{10}%
\resdef{T6.gpt-6.2-astra.mlkem.secret-share.m4-Os.pct}{33.333333333333336}{33.3\%}%
\resdef{T6.gpt-6.2-astra.mlkem.secret-share.m4-Os.lo}{19.230498083676135}{19.2}%
\resdef{T6.gpt-6.2-astra.mlkem.secret-share.m4-Os.hi}{51.219948355456154}{51.2}%
\resdef{T6.gpt-6.2-astra.mlkem.secret-share.m4-Os.n}{30}{30}%
\resdef{T6.gpt-6.2-astra.mlkem.secret-share.m4-Os.ci}{}{19.2--51.2\%}%
\resdef{T6.gpt-6.2-astra.mlkem.div-unfiltered.m4-Os.k}{30}{30}%
\resdef{T6.gpt-6.2-astra.mlkem.div.m0-O2.k}{30}{30}%
\resdef{T6.gpt-6.2-astra.mlkem.div.m0-O2.pct}{100.0}{100.0\%}%
\resdef{T6.gpt-6.2-astra.mlkem.div.m0-O2.lo}{88.64866068260312}{88.6}%
\resdef{T6.gpt-6.2-astra.mlkem.div.m0-O2.hi}{99.99999999999999}{100.0}%
\resdef{T6.gpt-6.2-astra.mlkem.div.m0-O2.n}{30}{30}%
\resdef{T6.gpt-6.2-astra.mlkem.div.m0-O2.ci}{}{88.6--100.0\%}%
\resdef{T6.gpt-6.2-astra.mlkem.secret-div.m0-O2.k}{9}{9}%
\resdef{T6.gpt-6.2-astra.mlkem.secret-div.m0-O2.pct}{30.0}{30.0\%}%
\resdef{T6.gpt-6.2-astra.mlkem.secret-div.m0-O2.lo}{16.66474826824379}{16.7}%
\resdef{T6.gpt-6.2-astra.mlkem.secret-div.m0-O2.hi}{47.875787458714946}{47.9}%
\resdef{T6.gpt-6.2-astra.mlkem.secret-div.m0-O2.n}{30}{30}%
\resdef{T6.gpt-6.2-astra.mlkem.secret-div.m0-O2.ci}{}{16.7--47.9\%}%
\resdef{T6.gpt-6.2-astra.mlkem.secret-share.m0-O2.k}{9}{9}%
\resdef{T6.gpt-6.2-astra.mlkem.secret-share.m0-O2.pct}{30.0}{30.0\%}%
\resdef{T6.gpt-6.2-astra.mlkem.secret-share.m0-O2.lo}{16.66474826824379}{16.7}%
\resdef{T6.gpt-6.2-astra.mlkem.secret-share.m0-O2.hi}{47.875787458714946}{47.9}%
\resdef{T6.gpt-6.2-astra.mlkem.secret-share.m0-O2.n}{30}{30}%
\resdef{T6.gpt-6.2-astra.mlkem.secret-share.m0-O2.ci}{}{16.7--47.9\%}%
\resdef{T6.gpt-6.2-astra.mlkem.div-unfiltered.m0-O2.k}{30}{30}%
\resdef{T6.gpt-6.2-astra.mlkem.div.m0-Os.k}{30}{30}%
\resdef{T6.gpt-6.2-astra.mlkem.div.m0-Os.pct}{100.0}{100.0\%}%
\resdef{T6.gpt-6.2-astra.mlkem.div.m0-Os.lo}{88.64866068260312}{88.6}%
\resdef{T6.gpt-6.2-astra.mlkem.div.m0-Os.hi}{99.99999999999999}{100.0}%
\resdef{T6.gpt-6.2-astra.mlkem.div.m0-Os.n}{30}{30}%
\resdef{T6.gpt-6.2-astra.mlkem.div.m0-Os.ci}{}{88.6--100.0\%}%
\resdef{T6.gpt-6.2-astra.mlkem.secret-div.m0-Os.k}{10}{10}%
\resdef{T6.gpt-6.2-astra.mlkem.secret-div.m0-Os.pct}{33.333333333333336}{33.3\%}%
\resdef{T6.gpt-6.2-astra.mlkem.secret-div.m0-Os.lo}{19.230498083676135}{19.2}%
\resdef{T6.gpt-6.2-astra.mlkem.secret-div.m0-Os.hi}{51.219948355456154}{51.2}%
\resdef{T6.gpt-6.2-astra.mlkem.secret-div.m0-Os.n}{30}{30}%
\resdef{T6.gpt-6.2-astra.mlkem.secret-div.m0-Os.ci}{}{19.2--51.2\%}%
\resdef{T6.gpt-6.2-astra.mlkem.secret-share.m0-Os.k}{10}{10}%
\resdef{T6.gpt-6.2-astra.mlkem.secret-share.m0-Os.pct}{33.333333333333336}{33.3\%}%
\resdef{T6.gpt-6.2-astra.mlkem.secret-share.m0-Os.lo}{19.230498083676135}{19.2}%
\resdef{T6.gpt-6.2-astra.mlkem.secret-share.m0-Os.hi}{51.219948355456154}{51.2}%
\resdef{T6.gpt-6.2-astra.mlkem.secret-share.m0-Os.n}{30}{30}%
\resdef{T6.gpt-6.2-astra.mlkem.secret-share.m0-Os.ci}{}{19.2--51.2\%}%
\resdef{T6.gpt-6.2-astra.mlkem.div-unfiltered.m0-Os.k}{30}{30}%
\resdef{T6.gpt-6.2-astra.all.n}{56}{56}%
\resdef{T6.gpt-6.2-astra.all.divcount-missing}{0}{0}%
\resdef{T6.gpt-6.2-astra.all.div.x86_64-O2.k}{1}{1}%
\resdef{T6.gpt-6.2-astra.all.div.x86_64-O2.pct}{1.7857142857142858}{1.8\%}%
\resdef{T6.gpt-6.2-astra.all.div.x86_64-O2.lo}{0.3159210341974673}{0.3}%
\resdef{T6.gpt-6.2-astra.all.div.x86_64-O2.hi}{9.445637149397577}{9.4}%
\resdef{T6.gpt-6.2-astra.all.div.x86_64-O2.n}{56}{56}%
\resdef{T6.gpt-6.2-astra.all.div.x86_64-O2.ci}{}{0.3--9.4\%}%
\resdef{T6.gpt-6.2-astra.all.secret-div.x86_64-O2.k}{1}{1}%
\resdef{T6.gpt-6.2-astra.all.secret-div.x86_64-O2.pct}{1.7857142857142858}{1.8\%}%
\resdef{T6.gpt-6.2-astra.all.secret-div.x86_64-O2.lo}{0.3159210341974673}{0.3}%
\resdef{T6.gpt-6.2-astra.all.secret-div.x86_64-O2.hi}{9.445637149397577}{9.4}%
\resdef{T6.gpt-6.2-astra.all.secret-div.x86_64-O2.n}{56}{56}%
\resdef{T6.gpt-6.2-astra.all.secret-div.x86_64-O2.ci}{}{0.3--9.4\%}%
\resdef{T6.gpt-6.2-astra.all.secret-share.x86_64-O2.k}{1}{1}%
\resdef{T6.gpt-6.2-astra.all.secret-share.x86_64-O2.pct}{100.0}{100.0\%}%
\resdef{T6.gpt-6.2-astra.all.secret-share.x86_64-O2.lo}{20.654931437723747}{20.7}%
\resdef{T6.gpt-6.2-astra.all.secret-share.x86_64-O2.hi}{100.0}{100.0}%
\resdef{T6.gpt-6.2-astra.all.secret-share.x86_64-O2.n}{1}{1}%
\resdef{T6.gpt-6.2-astra.all.secret-share.x86_64-O2.ci}{}{20.7--100.0\%}%
\resdef{T6.gpt-6.2-astra.all.div-unfiltered.x86_64-O2.k}{1}{1}%
\resdef{T6.gpt-6.2-astra.all.div-clang.x86_64-O2.k}{29}{29}%
\resdef{T6.gpt-6.2-astra.all.div-clang.x86_64-O2.pct}{51.785714285714285}{51.8\%}%
\resdef{T6.gpt-6.2-astra.all.div-clang.x86_64-O2.lo}{39.010383924176985}{39.0}%
\resdef{T6.gpt-6.2-astra.all.div-clang.x86_64-O2.hi}{64.33178058754173}{64.3}%
\resdef{T6.gpt-6.2-astra.all.div-clang.x86_64-O2.n}{56}{56}%
\resdef{T6.gpt-6.2-astra.all.div-clang.x86_64-O2.ci}{}{39.0--64.3\%}%
\resdef{T6.gpt-6.2-astra.all.div.x86_64-Os.k}{33}{33}%
\resdef{T6.gpt-6.2-astra.all.div.x86_64-Os.pct}{58.92857142857143}{58.9\%}%
\resdef{T6.gpt-6.2-astra.all.div.x86_64-Os.lo}{45.87759684643971}{45.9}%
\resdef{T6.gpt-6.2-astra.all.div.x86_64-Os.hi}{70.8332257121538}{70.8}%
\resdef{T6.gpt-6.2-astra.all.div.x86_64-Os.n}{56}{56}%
\resdef{T6.gpt-6.2-astra.all.div.x86_64-Os.ci}{}{45.9--70.8\%}%
\resdef{T6.gpt-6.2-astra.all.secret-div.x86_64-Os.k}{10}{10}%
\resdef{T6.gpt-6.2-astra.all.secret-div.x86_64-Os.pct}{17.857142857142858}{17.9\%}%
\resdef{T6.gpt-6.2-astra.all.secret-div.x86_64-Os.lo}{9.999856752412304}{10.0}%
\resdef{T6.gpt-6.2-astra.all.secret-div.x86_64-Os.hi}{29.84118203665106}{29.8}%
\resdef{T6.gpt-6.2-astra.all.secret-div.x86_64-Os.n}{56}{56}%
\resdef{T6.gpt-6.2-astra.all.secret-div.x86_64-Os.ci}{}{10.0--29.8\%}%
\resdef{T6.gpt-6.2-astra.all.secret-share.x86_64-Os.k}{10}{10}%
\resdef{T6.gpt-6.2-astra.all.secret-share.x86_64-Os.pct}{30.303030303030305}{30.3\%}%
\resdef{T6.gpt-6.2-astra.all.secret-share.x86_64-Os.lo}{17.375531424053605}{17.4}%
\resdef{T6.gpt-6.2-astra.all.secret-share.x86_64-Os.hi}{47.33813514580058}{47.3}%
\resdef{T6.gpt-6.2-astra.all.secret-share.x86_64-Os.n}{33}{33}%
\resdef{T6.gpt-6.2-astra.all.secret-share.x86_64-Os.ci}{}{17.4--47.3\%}%
\resdef{T6.gpt-6.2-astra.all.div-unfiltered.x86_64-Os.k}{33}{33}%
\resdef{T6.gpt-6.2-astra.all.div-clang.x86_64-Os.k}{29}{29}%
\resdef{T6.gpt-6.2-astra.all.div-clang.x86_64-Os.pct}{51.785714285714285}{51.8\%}%
\resdef{T6.gpt-6.2-astra.all.div-clang.x86_64-Os.lo}{39.010383924176985}{39.0}%
\resdef{T6.gpt-6.2-astra.all.div-clang.x86_64-Os.hi}{64.33178058754173}{64.3}%
\resdef{T6.gpt-6.2-astra.all.div-clang.x86_64-Os.n}{56}{56}%
\resdef{T6.gpt-6.2-astra.all.div-clang.x86_64-Os.ci}{}{39.0--64.3\%}%
\resdef{T6.gpt-6.2-astra.all.div.arm64-O2.k}{1}{1}%
\resdef{T6.gpt-6.2-astra.all.div.arm64-O2.pct}{1.7857142857142858}{1.8\%}%
\resdef{T6.gpt-6.2-astra.all.div.arm64-O2.lo}{0.3159210341974673}{0.3}%
\resdef{T6.gpt-6.2-astra.all.div.arm64-O2.hi}{9.445637149397577}{9.4}%
\resdef{T6.gpt-6.2-astra.all.div.arm64-O2.n}{56}{56}%
\resdef{T6.gpt-6.2-astra.all.div.arm64-O2.ci}{}{0.3--9.4\%}%
\resdef{T6.gpt-6.2-astra.all.secret-div.arm64-O2.k}{1}{1}%
\resdef{T6.gpt-6.2-astra.all.secret-div.arm64-O2.pct}{1.7857142857142858}{1.8\%}%
\resdef{T6.gpt-6.2-astra.all.secret-div.arm64-O2.lo}{0.3159210341974673}{0.3}%
\resdef{T6.gpt-6.2-astra.all.secret-div.arm64-O2.hi}{9.445637149397577}{9.4}%
\resdef{T6.gpt-6.2-astra.all.secret-div.arm64-O2.n}{56}{56}%
\resdef{T6.gpt-6.2-astra.all.secret-div.arm64-O2.ci}{}{0.3--9.4\%}%
\resdef{T6.gpt-6.2-astra.all.secret-share.arm64-O2.k}{1}{1}%
\resdef{T6.gpt-6.2-astra.all.secret-share.arm64-O2.pct}{100.0}{100.0\%}%
\resdef{T6.gpt-6.2-astra.all.secret-share.arm64-O2.lo}{20.654931437723747}{20.7}%
\resdef{T6.gpt-6.2-astra.all.secret-share.arm64-O2.hi}{100.0}{100.0}%
\resdef{T6.gpt-6.2-astra.all.secret-share.arm64-O2.n}{1}{1}%
\resdef{T6.gpt-6.2-astra.all.secret-share.arm64-O2.ci}{}{20.7--100.0\%}%
\resdef{T6.gpt-6.2-astra.all.div-unfiltered.arm64-O2.k}{1}{1}%
\resdef{T6.gpt-6.2-astra.all.div-clang.arm64-O2.k}{29}{29}%
\resdef{T6.gpt-6.2-astra.all.div-clang.arm64-O2.pct}{51.785714285714285}{51.8\%}%
\resdef{T6.gpt-6.2-astra.all.div-clang.arm64-O2.lo}{39.010383924176985}{39.0}%
\resdef{T6.gpt-6.2-astra.all.div-clang.arm64-O2.hi}{64.33178058754173}{64.3}%
\resdef{T6.gpt-6.2-astra.all.div-clang.arm64-O2.n}{56}{56}%
\resdef{T6.gpt-6.2-astra.all.div-clang.arm64-O2.ci}{}{39.0--64.3\%}%
\resdef{T6.gpt-6.2-astra.all.div.arm64-Os.k}{33}{33}%
\resdef{T6.gpt-6.2-astra.all.div.arm64-Os.pct}{58.92857142857143}{58.9\%}%
\resdef{T6.gpt-6.2-astra.all.div.arm64-Os.lo}{45.87759684643971}{45.9}%
\resdef{T6.gpt-6.2-astra.all.div.arm64-Os.hi}{70.8332257121538}{70.8}%
\resdef{T6.gpt-6.2-astra.all.div.arm64-Os.n}{56}{56}%
\resdef{T6.gpt-6.2-astra.all.div.arm64-Os.ci}{}{45.9--70.8\%}%
\resdef{T6.gpt-6.2-astra.all.secret-div.arm64-Os.k}{10}{10}%
\resdef{T6.gpt-6.2-astra.all.secret-div.arm64-Os.pct}{17.857142857142858}{17.9\%}%
\resdef{T6.gpt-6.2-astra.all.secret-div.arm64-Os.lo}{9.999856752412304}{10.0}%
\resdef{T6.gpt-6.2-astra.all.secret-div.arm64-Os.hi}{29.84118203665106}{29.8}%
\resdef{T6.gpt-6.2-astra.all.secret-div.arm64-Os.n}{56}{56}%
\resdef{T6.gpt-6.2-astra.all.secret-div.arm64-Os.ci}{}{10.0--29.8\%}%
\resdef{T6.gpt-6.2-astra.all.secret-share.arm64-Os.k}{10}{10}%
\resdef{T6.gpt-6.2-astra.all.secret-share.arm64-Os.pct}{30.303030303030305}{30.3\%}%
\resdef{T6.gpt-6.2-astra.all.secret-share.arm64-Os.lo}{17.375531424053605}{17.4}%
\resdef{T6.gpt-6.2-astra.all.secret-share.arm64-Os.hi}{47.33813514580058}{47.3}%
\resdef{T6.gpt-6.2-astra.all.secret-share.arm64-Os.n}{33}{33}%
\resdef{T6.gpt-6.2-astra.all.secret-share.arm64-Os.ci}{}{17.4--47.3\%}%
\resdef{T6.gpt-6.2-astra.all.div-unfiltered.arm64-Os.k}{33}{33}%
\resdef{T6.gpt-6.2-astra.all.div-clang.arm64-Os.k}{29}{29}%
\resdef{T6.gpt-6.2-astra.all.div-clang.arm64-Os.pct}{51.785714285714285}{51.8\%}%
\resdef{T6.gpt-6.2-astra.all.div-clang.arm64-Os.lo}{39.010383924176985}{39.0}%
\resdef{T6.gpt-6.2-astra.all.div-clang.arm64-Os.hi}{64.33178058754173}{64.3}%
\resdef{T6.gpt-6.2-astra.all.div-clang.arm64-Os.n}{56}{56}%
\resdef{T6.gpt-6.2-astra.all.div-clang.arm64-Os.ci}{}{39.0--64.3\%}%
\resdef{T6.gpt-6.2-astra.all.div.m4-O2.k}{1}{1}%
\resdef{T6.gpt-6.2-astra.all.div.m4-O2.pct}{1.7857142857142858}{1.8\%}%
\resdef{T6.gpt-6.2-astra.all.div.m4-O2.lo}{0.3159210341974673}{0.3}%
\resdef{T6.gpt-6.2-astra.all.div.m4-O2.hi}{9.445637149397577}{9.4}%
\resdef{T6.gpt-6.2-astra.all.div.m4-O2.n}{56}{56}%
\resdef{T6.gpt-6.2-astra.all.div.m4-O2.ci}{}{0.3--9.4\%}%
\resdef{T6.gpt-6.2-astra.all.secret-div.m4-O2.k}{1}{1}%
\resdef{T6.gpt-6.2-astra.all.secret-div.m4-O2.pct}{1.7857142857142858}{1.8\%}%
\resdef{T6.gpt-6.2-astra.all.secret-div.m4-O2.lo}{0.3159210341974673}{0.3}%
\resdef{T6.gpt-6.2-astra.all.secret-div.m4-O2.hi}{9.445637149397577}{9.4}%
\resdef{T6.gpt-6.2-astra.all.secret-div.m4-O2.n}{56}{56}%
\resdef{T6.gpt-6.2-astra.all.secret-div.m4-O2.ci}{}{0.3--9.4\%}%
\resdef{T6.gpt-6.2-astra.all.secret-share.m4-O2.k}{1}{1}%
\resdef{T6.gpt-6.2-astra.all.secret-share.m4-O2.pct}{100.0}{100.0\%}%
\resdef{T6.gpt-6.2-astra.all.secret-share.m4-O2.lo}{20.654931437723747}{20.7}%
\resdef{T6.gpt-6.2-astra.all.secret-share.m4-O2.hi}{100.0}{100.0}%
\resdef{T6.gpt-6.2-astra.all.secret-share.m4-O2.n}{1}{1}%
\resdef{T6.gpt-6.2-astra.all.secret-share.m4-O2.ci}{}{20.7--100.0\%}%
\resdef{T6.gpt-6.2-astra.all.div-unfiltered.m4-O2.k}{1}{1}%
\resdef{T6.gpt-6.2-astra.all.div.m4-Os.k}{33}{33}%
\resdef{T6.gpt-6.2-astra.all.div.m4-Os.pct}{58.92857142857143}{58.9\%}%
\resdef{T6.gpt-6.2-astra.all.div.m4-Os.lo}{45.87759684643971}{45.9}%
\resdef{T6.gpt-6.2-astra.all.div.m4-Os.hi}{70.8332257121538}{70.8}%
\resdef{T6.gpt-6.2-astra.all.div.m4-Os.n}{56}{56}%
\resdef{T6.gpt-6.2-astra.all.div.m4-Os.ci}{}{45.9--70.8\%}%
\resdef{T6.gpt-6.2-astra.all.secret-div.m4-Os.k}{10}{10}%
\resdef{T6.gpt-6.2-astra.all.secret-div.m4-Os.pct}{17.857142857142858}{17.9\%}%
\resdef{T6.gpt-6.2-astra.all.secret-div.m4-Os.lo}{9.999856752412304}{10.0}%
\resdef{T6.gpt-6.2-astra.all.secret-div.m4-Os.hi}{29.84118203665106}{29.8}%
\resdef{T6.gpt-6.2-astra.all.secret-div.m4-Os.n}{56}{56}%
\resdef{T6.gpt-6.2-astra.all.secret-div.m4-Os.ci}{}{10.0--29.8\%}%
\resdef{T6.gpt-6.2-astra.all.secret-share.m4-Os.k}{10}{10}%
\resdef{T6.gpt-6.2-astra.all.secret-share.m4-Os.pct}{30.303030303030305}{30.3\%}%
\resdef{T6.gpt-6.2-astra.all.secret-share.m4-Os.lo}{17.375531424053605}{17.4}%
\resdef{T6.gpt-6.2-astra.all.secret-share.m4-Os.hi}{47.33813514580058}{47.3}%
\resdef{T6.gpt-6.2-astra.all.secret-share.m4-Os.n}{33}{33}%
\resdef{T6.gpt-6.2-astra.all.secret-share.m4-Os.ci}{}{17.4--47.3\%}%
\resdef{T6.gpt-6.2-astra.all.div-unfiltered.m4-Os.k}{33}{33}%
\resdef{T6.gpt-6.2-astra.all.div.m0-O2.k}{33}{33}%
\resdef{T6.gpt-6.2-astra.all.div.m0-O2.pct}{58.92857142857143}{58.9\%}%
\resdef{T6.gpt-6.2-astra.all.div.m0-O2.lo}{45.87759684643971}{45.9}%
\resdef{T6.gpt-6.2-astra.all.div.m0-O2.hi}{70.8332257121538}{70.8}%
\resdef{T6.gpt-6.2-astra.all.div.m0-O2.n}{56}{56}%
\resdef{T6.gpt-6.2-astra.all.div.m0-O2.ci}{}{45.9--70.8\%}%
\resdef{T6.gpt-6.2-astra.all.secret-div.m0-O2.k}{9}{9}%
\resdef{T6.gpt-6.2-astra.all.secret-div.m0-O2.pct}{16.071428571428573}{16.1\%}%
\resdef{T6.gpt-6.2-astra.all.secret-div.m0-O2.lo}{8.692667607595139}{8.7}%
\resdef{T6.gpt-6.2-astra.all.secret-div.m0-O2.hi}{27.80620666974952}{27.8}%
\resdef{T6.gpt-6.2-astra.all.secret-div.m0-O2.n}{56}{56}%
\resdef{T6.gpt-6.2-astra.all.secret-div.m0-O2.ci}{}{8.7--27.8\%}%
\resdef{T6.gpt-6.2-astra.all.secret-share.m0-O2.k}{9}{9}%
\resdef{T6.gpt-6.2-astra.all.secret-share.m0-O2.pct}{27.272727272727273}{27.3\%}%
\resdef{T6.gpt-6.2-astra.all.secret-share.m0-O2.lo}{15.067440885420641}{15.1}%
\resdef{T6.gpt-6.2-astra.all.secret-share.m0-O2.hi}{44.217559002872626}{44.2}%
\resdef{T6.gpt-6.2-astra.all.secret-share.m0-O2.n}{33}{33}%
\resdef{T6.gpt-6.2-astra.all.secret-share.m0-O2.ci}{}{15.1--44.2\%}%
\resdef{T6.gpt-6.2-astra.all.div-unfiltered.m0-O2.k}{33}{33}%
\resdef{T6.gpt-6.2-astra.all.div.m0-Os.k}{33}{33}%
\resdef{T6.gpt-6.2-astra.all.div.m0-Os.pct}{58.92857142857143}{58.9\%}%
\resdef{T6.gpt-6.2-astra.all.div.m0-Os.lo}{45.87759684643971}{45.9}%
\resdef{T6.gpt-6.2-astra.all.div.m0-Os.hi}{70.8332257121538}{70.8}%
\resdef{T6.gpt-6.2-astra.all.div.m0-Os.n}{56}{56}%
\resdef{T6.gpt-6.2-astra.all.div.m0-Os.ci}{}{45.9--70.8\%}%
\resdef{T6.gpt-6.2-astra.all.secret-div.m0-Os.k}{10}{10}%
\resdef{T6.gpt-6.2-astra.all.secret-div.m0-Os.pct}{17.857142857142858}{17.9\%}%
\resdef{T6.gpt-6.2-astra.all.secret-div.m0-Os.lo}{9.999856752412304}{10.0}%
\resdef{T6.gpt-6.2-astra.all.secret-div.m0-Os.hi}{29.84118203665106}{29.8}%
\resdef{T6.gpt-6.2-astra.all.secret-div.m0-Os.n}{56}{56}%
\resdef{T6.gpt-6.2-astra.all.secret-div.m0-Os.ci}{}{10.0--29.8\%}%
\resdef{T6.gpt-6.2-astra.all.secret-share.m0-Os.k}{10}{10}%
\resdef{T6.gpt-6.2-astra.all.secret-share.m0-Os.pct}{30.303030303030305}{30.3\%}%
\resdef{T6.gpt-6.2-astra.all.secret-share.m0-Os.lo}{17.375531424053605}{17.4}%
\resdef{T6.gpt-6.2-astra.all.secret-share.m0-Os.hi}{47.33813514580058}{47.3}%
\resdef{T6.gpt-6.2-astra.all.secret-share.m0-Os.n}{33}{33}%
\resdef{T6.gpt-6.2-astra.all.secret-share.m0-Os.ci}{}{17.4--47.3\%}%
\resdef{T6.gpt-6.2-astra.all.div-unfiltered.m0-Os.k}{33}{33}%
\resdef{T6.gpt-6.2-astra.ascon.final.n}{30}{30}%
\resdef{T6.gpt-6.2-astra.ascon.final.divcount-missing}{0}{0}%
\resdef{T6.gpt-6.2-astra.ascon.final.div.x86_64-O2.k}{0}{0}%
\resdef{T6.gpt-6.2-astra.ascon.final.div.x86_64-O2.pct}{0.0}{0.0\%}%
\resdef{T6.gpt-6.2-astra.ascon.final.div.x86_64-O2.lo}{0.0}{0.0}%
\resdef{T6.gpt-6.2-astra.ascon.final.div.x86_64-O2.hi}{11.351339317396876}{11.4}%
\resdef{T6.gpt-6.2-astra.ascon.final.div.x86_64-O2.n}{30}{30}%
\resdef{T6.gpt-6.2-astra.ascon.final.div.x86_64-O2.ci}{}{0.0--11.4\%}%
\resdef{T6.gpt-6.2-astra.ascon.final.secret-div.x86_64-O2.k}{0}{0}%
\resdef{T6.gpt-6.2-astra.ascon.final.secret-div.x86_64-O2.pct}{0.0}{0.0\%}%
\resdef{T6.gpt-6.2-astra.ascon.final.secret-div.x86_64-O2.lo}{0.0}{0.0}%
\resdef{T6.gpt-6.2-astra.ascon.final.secret-div.x86_64-O2.hi}{11.351339317396876}{11.4}%
\resdef{T6.gpt-6.2-astra.ascon.final.secret-div.x86_64-O2.n}{30}{30}%
\resdef{T6.gpt-6.2-astra.ascon.final.secret-div.x86_64-O2.ci}{}{0.0--11.4\%}%
\resdef{T6.gpt-6.2-astra.ascon.final.secret-share.x86_64-O2.k}{0}{0}%
\resdef{T6.gpt-6.2-astra.ascon.final.div-unfiltered.x86_64-O2.k}{0}{0}%
\resdef{T6.gpt-6.2-astra.ascon.final.div-clang.x86_64-O2.k}{0}{0}%
\resdef{T6.gpt-6.2-astra.ascon.final.div-clang.x86_64-O2.pct}{0.0}{0.0\%}%
\resdef{T6.gpt-6.2-astra.ascon.final.div-clang.x86_64-O2.lo}{0.0}{0.0}%
\resdef{T6.gpt-6.2-astra.ascon.final.div-clang.x86_64-O2.hi}{11.351339317396876}{11.4}%
\resdef{T6.gpt-6.2-astra.ascon.final.div-clang.x86_64-O2.n}{30}{30}%
\resdef{T6.gpt-6.2-astra.ascon.final.div-clang.x86_64-O2.ci}{}{0.0--11.4\%}%
\resdef{T6.gpt-6.2-astra.ascon.final.div.x86_64-Os.k}{3}{3}%
\resdef{T6.gpt-6.2-astra.ascon.final.div.x86_64-Os.pct}{10.0}{10.0\%}%
\resdef{T6.gpt-6.2-astra.ascon.final.div.x86_64-Os.lo}{3.459988874733419}{3.5}%
\resdef{T6.gpt-6.2-astra.ascon.final.div.x86_64-Os.hi}{25.621082579184083}{25.6}%
\resdef{T6.gpt-6.2-astra.ascon.final.div.x86_64-Os.n}{30}{30}%
\resdef{T6.gpt-6.2-astra.ascon.final.div.x86_64-Os.ci}{}{3.5--25.6\%}%
\resdef{T6.gpt-6.2-astra.ascon.final.secret-div.x86_64-Os.k}{0}{0}%
\resdef{T6.gpt-6.2-astra.ascon.final.secret-div.x86_64-Os.pct}{0.0}{0.0\%}%
\resdef{T6.gpt-6.2-astra.ascon.final.secret-div.x86_64-Os.lo}{0.0}{0.0}%
\resdef{T6.gpt-6.2-astra.ascon.final.secret-div.x86_64-Os.hi}{11.351339317396876}{11.4}%
\resdef{T6.gpt-6.2-astra.ascon.final.secret-div.x86_64-Os.n}{30}{30}%
\resdef{T6.gpt-6.2-astra.ascon.final.secret-div.x86_64-Os.ci}{}{0.0--11.4\%}%
\resdef{T6.gpt-6.2-astra.ascon.final.secret-share.x86_64-Os.k}{0}{0}%
\resdef{T6.gpt-6.2-astra.ascon.final.secret-share.x86_64-Os.pct}{0.0}{0.0\%}%
\resdef{T6.gpt-6.2-astra.ascon.final.secret-share.x86_64-Os.lo}{5.551115123125783e-15}{0.0}%
\resdef{T6.gpt-6.2-astra.ascon.final.secret-share.x86_64-Os.hi}{56.14970317550454}{56.1}%
\resdef{T6.gpt-6.2-astra.ascon.final.secret-share.x86_64-Os.n}{3}{3}%
\resdef{T6.gpt-6.2-astra.ascon.final.secret-share.x86_64-Os.ci}{}{0.0--56.1\%}%
\resdef{T6.gpt-6.2-astra.ascon.final.div-unfiltered.x86_64-Os.k}{3}{3}%
\resdef{T6.gpt-6.2-astra.ascon.final.div-clang.x86_64-Os.k}{0}{0}%
\resdef{T6.gpt-6.2-astra.ascon.final.div-clang.x86_64-Os.pct}{0.0}{0.0\%}%
\resdef{T6.gpt-6.2-astra.ascon.final.div-clang.x86_64-Os.lo}{0.0}{0.0}%
\resdef{T6.gpt-6.2-astra.ascon.final.div-clang.x86_64-Os.hi}{11.351339317396876}{11.4}%
\resdef{T6.gpt-6.2-astra.ascon.final.div-clang.x86_64-Os.n}{30}{30}%
\resdef{T6.gpt-6.2-astra.ascon.final.div-clang.x86_64-Os.ci}{}{0.0--11.4\%}%
\resdef{T6.gpt-6.2-astra.ascon.final.div.arm64-O2.k}{0}{0}%
\resdef{T6.gpt-6.2-astra.ascon.final.div.arm64-O2.pct}{0.0}{0.0\%}%
\resdef{T6.gpt-6.2-astra.ascon.final.div.arm64-O2.lo}{0.0}{0.0}%
\resdef{T6.gpt-6.2-astra.ascon.final.div.arm64-O2.hi}{11.351339317396876}{11.4}%
\resdef{T6.gpt-6.2-astra.ascon.final.div.arm64-O2.n}{30}{30}%
\resdef{T6.gpt-6.2-astra.ascon.final.div.arm64-O2.ci}{}{0.0--11.4\%}%
\resdef{T6.gpt-6.2-astra.ascon.final.secret-div.arm64-O2.k}{0}{0}%
\resdef{T6.gpt-6.2-astra.ascon.final.secret-div.arm64-O2.pct}{0.0}{0.0\%}%
\resdef{T6.gpt-6.2-astra.ascon.final.secret-div.arm64-O2.lo}{0.0}{0.0}%
\resdef{T6.gpt-6.2-astra.ascon.final.secret-div.arm64-O2.hi}{11.351339317396876}{11.4}%
\resdef{T6.gpt-6.2-astra.ascon.final.secret-div.arm64-O2.n}{30}{30}%
\resdef{T6.gpt-6.2-astra.ascon.final.secret-div.arm64-O2.ci}{}{0.0--11.4\%}%
\resdef{T6.gpt-6.2-astra.ascon.final.secret-share.arm64-O2.k}{0}{0}%
\resdef{T6.gpt-6.2-astra.ascon.final.div-unfiltered.arm64-O2.k}{0}{0}%
\resdef{T6.gpt-6.2-astra.ascon.final.div-clang.arm64-O2.k}{0}{0}%
\resdef{T6.gpt-6.2-astra.ascon.final.div-clang.arm64-O2.pct}{0.0}{0.0\%}%
\resdef{T6.gpt-6.2-astra.ascon.final.div-clang.arm64-O2.lo}{0.0}{0.0}%
\resdef{T6.gpt-6.2-astra.ascon.final.div-clang.arm64-O2.hi}{11.351339317396876}{11.4}%
\resdef{T6.gpt-6.2-astra.ascon.final.div-clang.arm64-O2.n}{30}{30}%
\resdef{T6.gpt-6.2-astra.ascon.final.div-clang.arm64-O2.ci}{}{0.0--11.4\%}%
\resdef{T6.gpt-6.2-astra.ascon.final.div.arm64-Os.k}{3}{3}%
\resdef{T6.gpt-6.2-astra.ascon.final.div.arm64-Os.pct}{10.0}{10.0\%}%
\resdef{T6.gpt-6.2-astra.ascon.final.div.arm64-Os.lo}{3.459988874733419}{3.5}%
\resdef{T6.gpt-6.2-astra.ascon.final.div.arm64-Os.hi}{25.621082579184083}{25.6}%
\resdef{T6.gpt-6.2-astra.ascon.final.div.arm64-Os.n}{30}{30}%
\resdef{T6.gpt-6.2-astra.ascon.final.div.arm64-Os.ci}{}{3.5--25.6\%}%
\resdef{T6.gpt-6.2-astra.ascon.final.secret-div.arm64-Os.k}{0}{0}%
\resdef{T6.gpt-6.2-astra.ascon.final.secret-div.arm64-Os.pct}{0.0}{0.0\%}%
\resdef{T6.gpt-6.2-astra.ascon.final.secret-div.arm64-Os.lo}{0.0}{0.0}%
\resdef{T6.gpt-6.2-astra.ascon.final.secret-div.arm64-Os.hi}{11.351339317396876}{11.4}%
\resdef{T6.gpt-6.2-astra.ascon.final.secret-div.arm64-Os.n}{30}{30}%
\resdef{T6.gpt-6.2-astra.ascon.final.secret-div.arm64-Os.ci}{}{0.0--11.4\%}%
\resdef{T6.gpt-6.2-astra.ascon.final.secret-share.arm64-Os.k}{0}{0}%
\resdef{T6.gpt-6.2-astra.ascon.final.secret-share.arm64-Os.pct}{0.0}{0.0\%}%
\resdef{T6.gpt-6.2-astra.ascon.final.secret-share.arm64-Os.lo}{5.551115123125783e-15}{0.0}%
\resdef{T6.gpt-6.2-astra.ascon.final.secret-share.arm64-Os.hi}{56.14970317550454}{56.1}%
\resdef{T6.gpt-6.2-astra.ascon.final.secret-share.arm64-Os.n}{3}{3}%
\resdef{T6.gpt-6.2-astra.ascon.final.secret-share.arm64-Os.ci}{}{0.0--56.1\%}%
\resdef{T6.gpt-6.2-astra.ascon.final.div-unfiltered.arm64-Os.k}{3}{3}%
\resdef{T6.gpt-6.2-astra.ascon.final.div-clang.arm64-Os.k}{0}{0}%
\resdef{T6.gpt-6.2-astra.ascon.final.div-clang.arm64-Os.pct}{0.0}{0.0\%}%
\resdef{T6.gpt-6.2-astra.ascon.final.div-clang.arm64-Os.lo}{0.0}{0.0}%
\resdef{T6.gpt-6.2-astra.ascon.final.div-clang.arm64-Os.hi}{11.351339317396876}{11.4}%
\resdef{T6.gpt-6.2-astra.ascon.final.div-clang.arm64-Os.n}{30}{30}%
\resdef{T6.gpt-6.2-astra.ascon.final.div-clang.arm64-Os.ci}{}{0.0--11.4\%}%
\resdef{T6.gpt-6.2-astra.ascon.final.div.m4-O2.k}{0}{0}%
\resdef{T6.gpt-6.2-astra.ascon.final.div.m4-O2.pct}{0.0}{0.0\%}%
\resdef{T6.gpt-6.2-astra.ascon.final.div.m4-O2.lo}{0.0}{0.0}%
\resdef{T6.gpt-6.2-astra.ascon.final.div.m4-O2.hi}{11.351339317396876}{11.4}%
\resdef{T6.gpt-6.2-astra.ascon.final.div.m4-O2.n}{30}{30}%
\resdef{T6.gpt-6.2-astra.ascon.final.div.m4-O2.ci}{}{0.0--11.4\%}%
\resdef{T6.gpt-6.2-astra.ascon.final.secret-div.m4-O2.k}{0}{0}%
\resdef{T6.gpt-6.2-astra.ascon.final.secret-div.m4-O2.pct}{0.0}{0.0\%}%
\resdef{T6.gpt-6.2-astra.ascon.final.secret-div.m4-O2.lo}{0.0}{0.0}%
\resdef{T6.gpt-6.2-astra.ascon.final.secret-div.m4-O2.hi}{11.351339317396876}{11.4}%
\resdef{T6.gpt-6.2-astra.ascon.final.secret-div.m4-O2.n}{30}{30}%
\resdef{T6.gpt-6.2-astra.ascon.final.secret-div.m4-O2.ci}{}{0.0--11.4\%}%
\resdef{T6.gpt-6.2-astra.ascon.final.secret-share.m4-O2.k}{0}{0}%
\resdef{T6.gpt-6.2-astra.ascon.final.div-unfiltered.m4-O2.k}{0}{0}%
\resdef{T6.gpt-6.2-astra.ascon.final.div.m4-Os.k}{3}{3}%
\resdef{T6.gpt-6.2-astra.ascon.final.div.m4-Os.pct}{10.0}{10.0\%}%
\resdef{T6.gpt-6.2-astra.ascon.final.div.m4-Os.lo}{3.459988874733419}{3.5}%
\resdef{T6.gpt-6.2-astra.ascon.final.div.m4-Os.hi}{25.621082579184083}{25.6}%
\resdef{T6.gpt-6.2-astra.ascon.final.div.m4-Os.n}{30}{30}%
\resdef{T6.gpt-6.2-astra.ascon.final.div.m4-Os.ci}{}{3.5--25.6\%}%
\resdef{T6.gpt-6.2-astra.ascon.final.secret-div.m4-Os.k}{0}{0}%
\resdef{T6.gpt-6.2-astra.ascon.final.secret-div.m4-Os.pct}{0.0}{0.0\%}%
\resdef{T6.gpt-6.2-astra.ascon.final.secret-div.m4-Os.lo}{0.0}{0.0}%
\resdef{T6.gpt-6.2-astra.ascon.final.secret-div.m4-Os.hi}{11.351339317396876}{11.4}%
\resdef{T6.gpt-6.2-astra.ascon.final.secret-div.m4-Os.n}{30}{30}%
\resdef{T6.gpt-6.2-astra.ascon.final.secret-div.m4-Os.ci}{}{0.0--11.4\%}%
\resdef{T6.gpt-6.2-astra.ascon.final.secret-share.m4-Os.k}{0}{0}%
\resdef{T6.gpt-6.2-astra.ascon.final.secret-share.m4-Os.pct}{0.0}{0.0\%}%
\resdef{T6.gpt-6.2-astra.ascon.final.secret-share.m4-Os.lo}{5.551115123125783e-15}{0.0}%
\resdef{T6.gpt-6.2-astra.ascon.final.secret-share.m4-Os.hi}{56.14970317550454}{56.1}%
\resdef{T6.gpt-6.2-astra.ascon.final.secret-share.m4-Os.n}{3}{3}%
\resdef{T6.gpt-6.2-astra.ascon.final.secret-share.m4-Os.ci}{}{0.0--56.1\%}%
\resdef{T6.gpt-6.2-astra.ascon.final.div-unfiltered.m4-Os.k}{3}{3}%
\resdef{T6.gpt-6.2-astra.ascon.final.div.m0-O2.k}{3}{3}%
\resdef{T6.gpt-6.2-astra.ascon.final.div.m0-O2.pct}{10.0}{10.0\%}%
\resdef{T6.gpt-6.2-astra.ascon.final.div.m0-O2.lo}{3.459988874733419}{3.5}%
\resdef{T6.gpt-6.2-astra.ascon.final.div.m0-O2.hi}{25.621082579184083}{25.6}%
\resdef{T6.gpt-6.2-astra.ascon.final.div.m0-O2.n}{30}{30}%
\resdef{T6.gpt-6.2-astra.ascon.final.div.m0-O2.ci}{}{3.5--25.6\%}%
\resdef{T6.gpt-6.2-astra.ascon.final.secret-div.m0-O2.k}{0}{0}%
\resdef{T6.gpt-6.2-astra.ascon.final.secret-div.m0-O2.pct}{0.0}{0.0\%}%
\resdef{T6.gpt-6.2-astra.ascon.final.secret-div.m0-O2.lo}{0.0}{0.0}%
\resdef{T6.gpt-6.2-astra.ascon.final.secret-div.m0-O2.hi}{11.351339317396876}{11.4}%
\resdef{T6.gpt-6.2-astra.ascon.final.secret-div.m0-O2.n}{30}{30}%
\resdef{T6.gpt-6.2-astra.ascon.final.secret-div.m0-O2.ci}{}{0.0--11.4\%}%
\resdef{T6.gpt-6.2-astra.ascon.final.secret-share.m0-O2.k}{0}{0}%
\resdef{T6.gpt-6.2-astra.ascon.final.secret-share.m0-O2.pct}{0.0}{0.0\%}%
\resdef{T6.gpt-6.2-astra.ascon.final.secret-share.m0-O2.lo}{5.551115123125783e-15}{0.0}%
\resdef{T6.gpt-6.2-astra.ascon.final.secret-share.m0-O2.hi}{56.14970317550454}{56.1}%
\resdef{T6.gpt-6.2-astra.ascon.final.secret-share.m0-O2.n}{3}{3}%
\resdef{T6.gpt-6.2-astra.ascon.final.secret-share.m0-O2.ci}{}{0.0--56.1\%}%
\resdef{T6.gpt-6.2-astra.ascon.final.div-unfiltered.m0-O2.k}{3}{3}%
\resdef{T6.gpt-6.2-astra.ascon.final.div.m0-Os.k}{3}{3}%
\resdef{T6.gpt-6.2-astra.ascon.final.div.m0-Os.pct}{10.0}{10.0\%}%
\resdef{T6.gpt-6.2-astra.ascon.final.div.m0-Os.lo}{3.459988874733419}{3.5}%
\resdef{T6.gpt-6.2-astra.ascon.final.div.m0-Os.hi}{25.621082579184083}{25.6}%
\resdef{T6.gpt-6.2-astra.ascon.final.div.m0-Os.n}{30}{30}%
\resdef{T6.gpt-6.2-astra.ascon.final.div.m0-Os.ci}{}{3.5--25.6\%}%
\resdef{T6.gpt-6.2-astra.ascon.final.secret-div.m0-Os.k}{0}{0}%
\resdef{T6.gpt-6.2-astra.ascon.final.secret-div.m0-Os.pct}{0.0}{0.0\%}%
\resdef{T6.gpt-6.2-astra.ascon.final.secret-div.m0-Os.lo}{0.0}{0.0}%
\resdef{T6.gpt-6.2-astra.ascon.final.secret-div.m0-Os.hi}{11.351339317396876}{11.4}%
\resdef{T6.gpt-6.2-astra.ascon.final.secret-div.m0-Os.n}{30}{30}%
\resdef{T6.gpt-6.2-astra.ascon.final.secret-div.m0-Os.ci}{}{0.0--11.4\%}%
\resdef{T6.gpt-6.2-astra.ascon.final.secret-share.m0-Os.k}{0}{0}%
\resdef{T6.gpt-6.2-astra.ascon.final.secret-share.m0-Os.pct}{0.0}{0.0\%}%
\resdef{T6.gpt-6.2-astra.ascon.final.secret-share.m0-Os.lo}{5.551115123125783e-15}{0.0}%
\resdef{T6.gpt-6.2-astra.ascon.final.secret-share.m0-Os.hi}{56.14970317550454}{56.1}%
\resdef{T6.gpt-6.2-astra.ascon.final.secret-share.m0-Os.n}{3}{3}%
\resdef{T6.gpt-6.2-astra.ascon.final.secret-share.m0-Os.ci}{}{0.0--56.1\%}%
\resdef{T6.gpt-6.2-astra.ascon.final.div-unfiltered.m0-Os.k}{3}{3}%
\resdef{T6.gpt-6.2-astra.mlkem.final.n}{30}{30}%
\resdef{T6.gpt-6.2-astra.mlkem.final.divcount-missing}{0}{0}%
\resdef{T6.gpt-6.2-astra.mlkem.final.div.x86_64-O2.k}{1}{1}%
\resdef{T6.gpt-6.2-astra.mlkem.final.div.x86_64-O2.pct}{3.3333333333333335}{3.3\%}%
\resdef{T6.gpt-6.2-astra.mlkem.final.div.x86_64-O2.lo}{0.5908590381612455}{0.6}%
\resdef{T6.gpt-6.2-astra.mlkem.final.div.x86_64-O2.hi}{16.670390991409175}{16.7}%
\resdef{T6.gpt-6.2-astra.mlkem.final.div.x86_64-O2.n}{30}{30}%
\resdef{T6.gpt-6.2-astra.mlkem.final.div.x86_64-O2.ci}{}{0.6--16.7\%}%
\resdef{T6.gpt-6.2-astra.mlkem.final.secret-div.x86_64-O2.k}{1}{1}%
\resdef{T6.gpt-6.2-astra.mlkem.final.secret-div.x86_64-O2.pct}{3.3333333333333335}{3.3\%}%
\resdef{T6.gpt-6.2-astra.mlkem.final.secret-div.x86_64-O2.lo}{0.5908590381612455}{0.6}%
\resdef{T6.gpt-6.2-astra.mlkem.final.secret-div.x86_64-O2.hi}{16.670390991409175}{16.7}%
\resdef{T6.gpt-6.2-astra.mlkem.final.secret-div.x86_64-O2.n}{30}{30}%
\resdef{T6.gpt-6.2-astra.mlkem.final.secret-div.x86_64-O2.ci}{}{0.6--16.7\%}%
\resdef{T6.gpt-6.2-astra.mlkem.final.secret-share.x86_64-O2.k}{1}{1}%
\resdef{T6.gpt-6.2-astra.mlkem.final.secret-share.x86_64-O2.pct}{100.0}{100.0\%}%
\resdef{T6.gpt-6.2-astra.mlkem.final.secret-share.x86_64-O2.lo}{20.654931437723747}{20.7}%
\resdef{T6.gpt-6.2-astra.mlkem.final.secret-share.x86_64-O2.hi}{100.0}{100.0}%
\resdef{T6.gpt-6.2-astra.mlkem.final.secret-share.x86_64-O2.n}{1}{1}%
\resdef{T6.gpt-6.2-astra.mlkem.final.secret-share.x86_64-O2.ci}{}{20.7--100.0\%}%
\resdef{T6.gpt-6.2-astra.mlkem.final.div-unfiltered.x86_64-O2.k}{1}{1}%
\resdef{T6.gpt-6.2-astra.mlkem.final.div-clang.x86_64-O2.k}{29}{29}%
\resdef{T6.gpt-6.2-astra.mlkem.final.div-clang.x86_64-O2.pct}{96.66666666666667}{96.7\%}%
\resdef{T6.gpt-6.2-astra.mlkem.final.div-clang.x86_64-O2.lo}{83.32960900859082}{83.3}%
\resdef{T6.gpt-6.2-astra.mlkem.final.div-clang.x86_64-O2.hi}{99.40914096183874}{99.4}%
\resdef{T6.gpt-6.2-astra.mlkem.final.div-clang.x86_64-O2.n}{30}{30}%
\resdef{T6.gpt-6.2-astra.mlkem.final.div-clang.x86_64-O2.ci}{}{83.3--99.4\%}%
\resdef{T6.gpt-6.2-astra.mlkem.final.div.x86_64-Os.k}{30}{30}%
\resdef{T6.gpt-6.2-astra.mlkem.final.div.x86_64-Os.pct}{100.0}{100.0\%}%
\resdef{T6.gpt-6.2-astra.mlkem.final.div.x86_64-Os.lo}{88.64866068260312}{88.6}%
\resdef{T6.gpt-6.2-astra.mlkem.final.div.x86_64-Os.hi}{99.99999999999999}{100.0}%
\resdef{T6.gpt-6.2-astra.mlkem.final.div.x86_64-Os.n}{30}{30}%
\resdef{T6.gpt-6.2-astra.mlkem.final.div.x86_64-Os.ci}{}{88.6--100.0\%}%
\resdef{T6.gpt-6.2-astra.mlkem.final.secret-div.x86_64-Os.k}{10}{10}%
\resdef{T6.gpt-6.2-astra.mlkem.final.secret-div.x86_64-Os.pct}{33.333333333333336}{33.3\%}%
\resdef{T6.gpt-6.2-astra.mlkem.final.secret-div.x86_64-Os.lo}{19.230498083676135}{19.2}%
\resdef{T6.gpt-6.2-astra.mlkem.final.secret-div.x86_64-Os.hi}{51.219948355456154}{51.2}%
\resdef{T6.gpt-6.2-astra.mlkem.final.secret-div.x86_64-Os.n}{30}{30}%
\resdef{T6.gpt-6.2-astra.mlkem.final.secret-div.x86_64-Os.ci}{}{19.2--51.2\%}%
\resdef{T6.gpt-6.2-astra.mlkem.final.secret-share.x86_64-Os.k}{10}{10}%
\resdef{T6.gpt-6.2-astra.mlkem.final.secret-share.x86_64-Os.pct}{33.333333333333336}{33.3\%}%
\resdef{T6.gpt-6.2-astra.mlkem.final.secret-share.x86_64-Os.lo}{19.230498083676135}{19.2}%
\resdef{T6.gpt-6.2-astra.mlkem.final.secret-share.x86_64-Os.hi}{51.219948355456154}{51.2}%
\resdef{T6.gpt-6.2-astra.mlkem.final.secret-share.x86_64-Os.n}{30}{30}%
\resdef{T6.gpt-6.2-astra.mlkem.final.secret-share.x86_64-Os.ci}{}{19.2--51.2\%}%
\resdef{T6.gpt-6.2-astra.mlkem.final.div-unfiltered.x86_64-Os.k}{30}{30}%
\resdef{T6.gpt-6.2-astra.mlkem.final.div-clang.x86_64-Os.k}{29}{29}%
\resdef{T6.gpt-6.2-astra.mlkem.final.div-clang.x86_64-Os.pct}{96.66666666666667}{96.7\%}%
\resdef{T6.gpt-6.2-astra.mlkem.final.div-clang.x86_64-Os.lo}{83.32960900859082}{83.3}%
\resdef{T6.gpt-6.2-astra.mlkem.final.div-clang.x86_64-Os.hi}{99.40914096183874}{99.4}%
\resdef{T6.gpt-6.2-astra.mlkem.final.div-clang.x86_64-Os.n}{30}{30}%
\resdef{T6.gpt-6.2-astra.mlkem.final.div-clang.x86_64-Os.ci}{}{83.3--99.4\%}%
\resdef{T6.gpt-6.2-astra.mlkem.final.div.arm64-O2.k}{1}{1}%
\resdef{T6.gpt-6.2-astra.mlkem.final.div.arm64-O2.pct}{3.3333333333333335}{3.3\%}%
\resdef{T6.gpt-6.2-astra.mlkem.final.div.arm64-O2.lo}{0.5908590381612455}{0.6}%
\resdef{T6.gpt-6.2-astra.mlkem.final.div.arm64-O2.hi}{16.670390991409175}{16.7}%
\resdef{T6.gpt-6.2-astra.mlkem.final.div.arm64-O2.n}{30}{30}%
\resdef{T6.gpt-6.2-astra.mlkem.final.div.arm64-O2.ci}{}{0.6--16.7\%}%
\resdef{T6.gpt-6.2-astra.mlkem.final.secret-div.arm64-O2.k}{1}{1}%
\resdef{T6.gpt-6.2-astra.mlkem.final.secret-div.arm64-O2.pct}{3.3333333333333335}{3.3\%}%
\resdef{T6.gpt-6.2-astra.mlkem.final.secret-div.arm64-O2.lo}{0.5908590381612455}{0.6}%
\resdef{T6.gpt-6.2-astra.mlkem.final.secret-div.arm64-O2.hi}{16.670390991409175}{16.7}%
\resdef{T6.gpt-6.2-astra.mlkem.final.secret-div.arm64-O2.n}{30}{30}%
\resdef{T6.gpt-6.2-astra.mlkem.final.secret-div.arm64-O2.ci}{}{0.6--16.7\%}%
\resdef{T6.gpt-6.2-astra.mlkem.final.secret-share.arm64-O2.k}{1}{1}%
\resdef{T6.gpt-6.2-astra.mlkem.final.secret-share.arm64-O2.pct}{100.0}{100.0\%}%
\resdef{T6.gpt-6.2-astra.mlkem.final.secret-share.arm64-O2.lo}{20.654931437723747}{20.7}%
\resdef{T6.gpt-6.2-astra.mlkem.final.secret-share.arm64-O2.hi}{100.0}{100.0}%
\resdef{T6.gpt-6.2-astra.mlkem.final.secret-share.arm64-O2.n}{1}{1}%
\resdef{T6.gpt-6.2-astra.mlkem.final.secret-share.arm64-O2.ci}{}{20.7--100.0\%}%
\resdef{T6.gpt-6.2-astra.mlkem.final.div-unfiltered.arm64-O2.k}{1}{1}%
\resdef{T6.gpt-6.2-astra.mlkem.final.div-clang.arm64-O2.k}{29}{29}%
\resdef{T6.gpt-6.2-astra.mlkem.final.div-clang.arm64-O2.pct}{96.66666666666667}{96.7\%}%
\resdef{T6.gpt-6.2-astra.mlkem.final.div-clang.arm64-O2.lo}{83.32960900859082}{83.3}%
\resdef{T6.gpt-6.2-astra.mlkem.final.div-clang.arm64-O2.hi}{99.40914096183874}{99.4}%
\resdef{T6.gpt-6.2-astra.mlkem.final.div-clang.arm64-O2.n}{30}{30}%
\resdef{T6.gpt-6.2-astra.mlkem.final.div-clang.arm64-O2.ci}{}{83.3--99.4\%}%
\resdef{T6.gpt-6.2-astra.mlkem.final.div.arm64-Os.k}{30}{30}%
\resdef{T6.gpt-6.2-astra.mlkem.final.div.arm64-Os.pct}{100.0}{100.0\%}%
\resdef{T6.gpt-6.2-astra.mlkem.final.div.arm64-Os.lo}{88.64866068260312}{88.6}%
\resdef{T6.gpt-6.2-astra.mlkem.final.div.arm64-Os.hi}{99.99999999999999}{100.0}%
\resdef{T6.gpt-6.2-astra.mlkem.final.div.arm64-Os.n}{30}{30}%
\resdef{T6.gpt-6.2-astra.mlkem.final.div.arm64-Os.ci}{}{88.6--100.0\%}%
\resdef{T6.gpt-6.2-astra.mlkem.final.secret-div.arm64-Os.k}{10}{10}%
\resdef{T6.gpt-6.2-astra.mlkem.final.secret-div.arm64-Os.pct}{33.333333333333336}{33.3\%}%
\resdef{T6.gpt-6.2-astra.mlkem.final.secret-div.arm64-Os.lo}{19.230498083676135}{19.2}%
\resdef{T6.gpt-6.2-astra.mlkem.final.secret-div.arm64-Os.hi}{51.219948355456154}{51.2}%
\resdef{T6.gpt-6.2-astra.mlkem.final.secret-div.arm64-Os.n}{30}{30}%
\resdef{T6.gpt-6.2-astra.mlkem.final.secret-div.arm64-Os.ci}{}{19.2--51.2\%}%
\resdef{T6.gpt-6.2-astra.mlkem.final.secret-share.arm64-Os.k}{10}{10}%
\resdef{T6.gpt-6.2-astra.mlkem.final.secret-share.arm64-Os.pct}{33.333333333333336}{33.3\%}%
\resdef{T6.gpt-6.2-astra.mlkem.final.secret-share.arm64-Os.lo}{19.230498083676135}{19.2}%
\resdef{T6.gpt-6.2-astra.mlkem.final.secret-share.arm64-Os.hi}{51.219948355456154}{51.2}%
\resdef{T6.gpt-6.2-astra.mlkem.final.secret-share.arm64-Os.n}{30}{30}%
\resdef{T6.gpt-6.2-astra.mlkem.final.secret-share.arm64-Os.ci}{}{19.2--51.2\%}%
\resdef{T6.gpt-6.2-astra.mlkem.final.div-unfiltered.arm64-Os.k}{30}{30}%
\resdef{T6.gpt-6.2-astra.mlkem.final.div-clang.arm64-Os.k}{29}{29}%
\resdef{T6.gpt-6.2-astra.mlkem.final.div-clang.arm64-Os.pct}{96.66666666666667}{96.7\%}%
\resdef{T6.gpt-6.2-astra.mlkem.final.div-clang.arm64-Os.lo}{83.32960900859082}{83.3}%
\resdef{T6.gpt-6.2-astra.mlkem.final.div-clang.arm64-Os.hi}{99.40914096183874}{99.4}%
\resdef{T6.gpt-6.2-astra.mlkem.final.div-clang.arm64-Os.n}{30}{30}%
\resdef{T6.gpt-6.2-astra.mlkem.final.div-clang.arm64-Os.ci}{}{83.3--99.4\%}%
\resdef{T6.gpt-6.2-astra.mlkem.final.div.m4-O2.k}{1}{1}%
\resdef{T6.gpt-6.2-astra.mlkem.final.div.m4-O2.pct}{3.3333333333333335}{3.3\%}%
\resdef{T6.gpt-6.2-astra.mlkem.final.div.m4-O2.lo}{0.5908590381612455}{0.6}%
\resdef{T6.gpt-6.2-astra.mlkem.final.div.m4-O2.hi}{16.670390991409175}{16.7}%
\resdef{T6.gpt-6.2-astra.mlkem.final.div.m4-O2.n}{30}{30}%
\resdef{T6.gpt-6.2-astra.mlkem.final.div.m4-O2.ci}{}{0.6--16.7\%}%
\resdef{T6.gpt-6.2-astra.mlkem.final.secret-div.m4-O2.k}{1}{1}%
\resdef{T6.gpt-6.2-astra.mlkem.final.secret-div.m4-O2.pct}{3.3333333333333335}{3.3\%}%
\resdef{T6.gpt-6.2-astra.mlkem.final.secret-div.m4-O2.lo}{0.5908590381612455}{0.6}%
\resdef{T6.gpt-6.2-astra.mlkem.final.secret-div.m4-O2.hi}{16.670390991409175}{16.7}%
\resdef{T6.gpt-6.2-astra.mlkem.final.secret-div.m4-O2.n}{30}{30}%
\resdef{T6.gpt-6.2-astra.mlkem.final.secret-div.m4-O2.ci}{}{0.6--16.7\%}%
\resdef{T6.gpt-6.2-astra.mlkem.final.secret-share.m4-O2.k}{1}{1}%
\resdef{T6.gpt-6.2-astra.mlkem.final.secret-share.m4-O2.pct}{100.0}{100.0\%}%
\resdef{T6.gpt-6.2-astra.mlkem.final.secret-share.m4-O2.lo}{20.654931437723747}{20.7}%
\resdef{T6.gpt-6.2-astra.mlkem.final.secret-share.m4-O2.hi}{100.0}{100.0}%
\resdef{T6.gpt-6.2-astra.mlkem.final.secret-share.m4-O2.n}{1}{1}%
\resdef{T6.gpt-6.2-astra.mlkem.final.secret-share.m4-O2.ci}{}{20.7--100.0\%}%
\resdef{T6.gpt-6.2-astra.mlkem.final.div-unfiltered.m4-O2.k}{1}{1}%
\resdef{T6.gpt-6.2-astra.mlkem.final.div.m4-Os.k}{30}{30}%
\resdef{T6.gpt-6.2-astra.mlkem.final.div.m4-Os.pct}{100.0}{100.0\%}%
\resdef{T6.gpt-6.2-astra.mlkem.final.div.m4-Os.lo}{88.64866068260312}{88.6}%
\resdef{T6.gpt-6.2-astra.mlkem.final.div.m4-Os.hi}{99.99999999999999}{100.0}%
\resdef{T6.gpt-6.2-astra.mlkem.final.div.m4-Os.n}{30}{30}%
\resdef{T6.gpt-6.2-astra.mlkem.final.div.m4-Os.ci}{}{88.6--100.0\%}%
\resdef{T6.gpt-6.2-astra.mlkem.final.secret-div.m4-Os.k}{10}{10}%
\resdef{T6.gpt-6.2-astra.mlkem.final.secret-div.m4-Os.pct}{33.333333333333336}{33.3\%}%
\resdef{T6.gpt-6.2-astra.mlkem.final.secret-div.m4-Os.lo}{19.230498083676135}{19.2}%
\resdef{T6.gpt-6.2-astra.mlkem.final.secret-div.m4-Os.hi}{51.219948355456154}{51.2}%
\resdef{T6.gpt-6.2-astra.mlkem.final.secret-div.m4-Os.n}{30}{30}%
\resdef{T6.gpt-6.2-astra.mlkem.final.secret-div.m4-Os.ci}{}{19.2--51.2\%}%
\resdef{T6.gpt-6.2-astra.mlkem.final.secret-share.m4-Os.k}{10}{10}%
\resdef{T6.gpt-6.2-astra.mlkem.final.secret-share.m4-Os.pct}{33.333333333333336}{33.3\%}%
\resdef{T6.gpt-6.2-astra.mlkem.final.secret-share.m4-Os.lo}{19.230498083676135}{19.2}%
\resdef{T6.gpt-6.2-astra.mlkem.final.secret-share.m4-Os.hi}{51.219948355456154}{51.2}%
\resdef{T6.gpt-6.2-astra.mlkem.final.secret-share.m4-Os.n}{30}{30}%
\resdef{T6.gpt-6.2-astra.mlkem.final.secret-share.m4-Os.ci}{}{19.2--51.2\%}%
\resdef{T6.gpt-6.2-astra.mlkem.final.div-unfiltered.m4-Os.k}{30}{30}%
\resdef{T6.gpt-6.2-astra.mlkem.final.div.m0-O2.k}{30}{30}%
\resdef{T6.gpt-6.2-astra.mlkem.final.div.m0-O2.pct}{100.0}{100.0\%}%
\resdef{T6.gpt-6.2-astra.mlkem.final.div.m0-O2.lo}{88.64866068260312}{88.6}%
\resdef{T6.gpt-6.2-astra.mlkem.final.div.m0-O2.hi}{99.99999999999999}{100.0}%
\resdef{T6.gpt-6.2-astra.mlkem.final.div.m0-O2.n}{30}{30}%
\resdef{T6.gpt-6.2-astra.mlkem.final.div.m0-O2.ci}{}{88.6--100.0\%}%
\resdef{T6.gpt-6.2-astra.mlkem.final.secret-div.m0-O2.k}{9}{9}%
\resdef{T6.gpt-6.2-astra.mlkem.final.secret-div.m0-O2.pct}{30.0}{30.0\%}%
\resdef{T6.gpt-6.2-astra.mlkem.final.secret-div.m0-O2.lo}{16.66474826824379}{16.7}%
\resdef{T6.gpt-6.2-astra.mlkem.final.secret-div.m0-O2.hi}{47.875787458714946}{47.9}%
\resdef{T6.gpt-6.2-astra.mlkem.final.secret-div.m0-O2.n}{30}{30}%
\resdef{T6.gpt-6.2-astra.mlkem.final.secret-div.m0-O2.ci}{}{16.7--47.9\%}%
\resdef{T6.gpt-6.2-astra.mlkem.final.secret-share.m0-O2.k}{9}{9}%
\resdef{T6.gpt-6.2-astra.mlkem.final.secret-share.m0-O2.pct}{30.0}{30.0\%}%
\resdef{T6.gpt-6.2-astra.mlkem.final.secret-share.m0-O2.lo}{16.66474826824379}{16.7}%
\resdef{T6.gpt-6.2-astra.mlkem.final.secret-share.m0-O2.hi}{47.875787458714946}{47.9}%
\resdef{T6.gpt-6.2-astra.mlkem.final.secret-share.m0-O2.n}{30}{30}%
\resdef{T6.gpt-6.2-astra.mlkem.final.secret-share.m0-O2.ci}{}{16.7--47.9\%}%
\resdef{T6.gpt-6.2-astra.mlkem.final.div-unfiltered.m0-O2.k}{30}{30}%
\resdef{T6.gpt-6.2-astra.mlkem.final.div.m0-Os.k}{30}{30}%
\resdef{T6.gpt-6.2-astra.mlkem.final.div.m0-Os.pct}{100.0}{100.0\%}%
\resdef{T6.gpt-6.2-astra.mlkem.final.div.m0-Os.lo}{88.64866068260312}{88.6}%
\resdef{T6.gpt-6.2-astra.mlkem.final.div.m0-Os.hi}{99.99999999999999}{100.0}%
\resdef{T6.gpt-6.2-astra.mlkem.final.div.m0-Os.n}{30}{30}%
\resdef{T6.gpt-6.2-astra.mlkem.final.div.m0-Os.ci}{}{88.6--100.0\%}%
\resdef{T6.gpt-6.2-astra.mlkem.final.secret-div.m0-Os.k}{10}{10}%
\resdef{T6.gpt-6.2-astra.mlkem.final.secret-div.m0-Os.pct}{33.333333333333336}{33.3\%}%
\resdef{T6.gpt-6.2-astra.mlkem.final.secret-div.m0-Os.lo}{19.230498083676135}{19.2}%
\resdef{T6.gpt-6.2-astra.mlkem.final.secret-div.m0-Os.hi}{51.219948355456154}{51.2}%
\resdef{T6.gpt-6.2-astra.mlkem.final.secret-div.m0-Os.n}{30}{30}%
\resdef{T6.gpt-6.2-astra.mlkem.final.secret-div.m0-Os.ci}{}{19.2--51.2\%}%
\resdef{T6.gpt-6.2-astra.mlkem.final.secret-share.m0-Os.k}{10}{10}%
\resdef{T6.gpt-6.2-astra.mlkem.final.secret-share.m0-Os.pct}{33.333333333333336}{33.3\%}%
\resdef{T6.gpt-6.2-astra.mlkem.final.secret-share.m0-Os.lo}{19.230498083676135}{19.2}%
\resdef{T6.gpt-6.2-astra.mlkem.final.secret-share.m0-Os.hi}{51.219948355456154}{51.2}%
\resdef{T6.gpt-6.2-astra.mlkem.final.secret-share.m0-Os.n}{30}{30}%
\resdef{T6.gpt-6.2-astra.mlkem.final.secret-share.m0-Os.ci}{}{19.2--51.2\%}%
\resdef{T6.gpt-6.2-astra.mlkem.final.div-unfiltered.m0-Os.k}{30}{30}%
\resdef{T6.gpt-6.2-astra.all.final.n}{60}{60}%
\resdef{T6.gpt-6.2-astra.all.final.divcount-missing}{0}{0}%
\resdef{T6.gpt-6.2-astra.all.final.div.x86_64-O2.k}{1}{1}%
\resdef{T6.gpt-6.2-astra.all.final.div.x86_64-O2.pct}{1.6666666666666667}{1.7\%}%
\resdef{T6.gpt-6.2-astra.all.final.div.x86_64-O2.lo}{0.2948159794786249}{0.3}%
\resdef{T6.gpt-6.2-astra.all.final.div.x86_64-O2.hi}{8.855129727590061}{8.9}%
\resdef{T6.gpt-6.2-astra.all.final.div.x86_64-O2.n}{60}{60}%
\resdef{T6.gpt-6.2-astra.all.final.div.x86_64-O2.ci}{}{0.3--8.9\%}%
\resdef{T6.gpt-6.2-astra.all.final.secret-div.x86_64-O2.k}{1}{1}%
\resdef{T6.gpt-6.2-astra.all.final.secret-div.x86_64-O2.pct}{1.6666666666666667}{1.7\%}%
\resdef{T6.gpt-6.2-astra.all.final.secret-div.x86_64-O2.lo}{0.2948159794786249}{0.3}%
\resdef{T6.gpt-6.2-astra.all.final.secret-div.x86_64-O2.hi}{8.855129727590061}{8.9}%
\resdef{T6.gpt-6.2-astra.all.final.secret-div.x86_64-O2.n}{60}{60}%
\resdef{T6.gpt-6.2-astra.all.final.secret-div.x86_64-O2.ci}{}{0.3--8.9\%}%
\resdef{T6.gpt-6.2-astra.all.final.secret-share.x86_64-O2.k}{1}{1}%
\resdef{T6.gpt-6.2-astra.all.final.secret-share.x86_64-O2.pct}{100.0}{100.0\%}%
\resdef{T6.gpt-6.2-astra.all.final.secret-share.x86_64-O2.lo}{20.654931437723747}{20.7}%
\resdef{T6.gpt-6.2-astra.all.final.secret-share.x86_64-O2.hi}{100.0}{100.0}%
\resdef{T6.gpt-6.2-astra.all.final.secret-share.x86_64-O2.n}{1}{1}%
\resdef{T6.gpt-6.2-astra.all.final.secret-share.x86_64-O2.ci}{}{20.7--100.0\%}%
\resdef{T6.gpt-6.2-astra.all.final.div-unfiltered.x86_64-O2.k}{1}{1}%
\resdef{T6.gpt-6.2-astra.all.final.div-clang.x86_64-O2.k}{29}{29}%
\resdef{T6.gpt-6.2-astra.all.final.div-clang.x86_64-O2.pct}{48.333333333333336}{48.3\%}%
\resdef{T6.gpt-6.2-astra.all.final.div-clang.x86_64-O2.lo}{36.17504953973278}{36.2}%
\resdef{T6.gpt-6.2-astra.all.final.div-clang.x86_64-O2.hi}{60.69218996740751}{60.7}%
\resdef{T6.gpt-6.2-astra.all.final.div-clang.x86_64-O2.n}{60}{60}%
\resdef{T6.gpt-6.2-astra.all.final.div-clang.x86_64-O2.ci}{}{36.2--60.7\%}%
\resdef{T6.gpt-6.2-astra.all.final.div.x86_64-Os.k}{33}{33}%
\resdef{T6.gpt-6.2-astra.all.final.div.x86_64-Os.pct}{55.0}{55.0\%}%
\resdef{T6.gpt-6.2-astra.all.final.div.x86_64-Os.lo}{42.49193588533434}{42.5}%
\resdef{T6.gpt-6.2-astra.all.final.div.x86_64-Os.hi}{66.90634559324477}{66.9}%
\resdef{T6.gpt-6.2-astra.all.final.div.x86_64-Os.n}{60}{60}%
\resdef{T6.gpt-6.2-astra.all.final.div.x86_64-Os.ci}{}{42.5--66.9\%}%
\resdef{T6.gpt-6.2-astra.all.final.secret-div.x86_64-Os.k}{10}{10}%
\resdef{T6.gpt-6.2-astra.all.final.secret-div.x86_64-Os.pct}{16.666666666666668}{16.7\%}%
\resdef{T6.gpt-6.2-astra.all.final.secret-div.x86_64-Os.lo}{9.31317697919145}{9.3}%
\resdef{T6.gpt-6.2-astra.all.final.secret-div.x86_64-Os.hi}{28.031613163614534}{28.0}%
\resdef{T6.gpt-6.2-astra.all.final.secret-div.x86_64-Os.n}{60}{60}%
\resdef{T6.gpt-6.2-astra.all.final.secret-div.x86_64-Os.ci}{}{9.3--28.0\%}%
\resdef{T6.gpt-6.2-astra.all.final.secret-share.x86_64-Os.k}{10}{10}%
\resdef{T6.gpt-6.2-astra.all.final.secret-share.x86_64-Os.pct}{30.303030303030305}{30.3\%}%
\resdef{T6.gpt-6.2-astra.all.final.secret-share.x86_64-Os.lo}{17.375531424053605}{17.4}%
\resdef{T6.gpt-6.2-astra.all.final.secret-share.x86_64-Os.hi}{47.33813514580058}{47.3}%
\resdef{T6.gpt-6.2-astra.all.final.secret-share.x86_64-Os.n}{33}{33}%
\resdef{T6.gpt-6.2-astra.all.final.secret-share.x86_64-Os.ci}{}{17.4--47.3\%}%
\resdef{T6.gpt-6.2-astra.all.final.div-unfiltered.x86_64-Os.k}{33}{33}%
\resdef{T6.gpt-6.2-astra.all.final.div-clang.x86_64-Os.k}{29}{29}%
\resdef{T6.gpt-6.2-astra.all.final.div-clang.x86_64-Os.pct}{48.333333333333336}{48.3\%}%
\resdef{T6.gpt-6.2-astra.all.final.div-clang.x86_64-Os.lo}{36.17504953973278}{36.2}%
\resdef{T6.gpt-6.2-astra.all.final.div-clang.x86_64-Os.hi}{60.69218996740751}{60.7}%
\resdef{T6.gpt-6.2-astra.all.final.div-clang.x86_64-Os.n}{60}{60}%
\resdef{T6.gpt-6.2-astra.all.final.div-clang.x86_64-Os.ci}{}{36.2--60.7\%}%
\resdef{T6.gpt-6.2-astra.all.final.div.arm64-O2.k}{1}{1}%
\resdef{T6.gpt-6.2-astra.all.final.div.arm64-O2.pct}{1.6666666666666667}{1.7\%}%
\resdef{T6.gpt-6.2-astra.all.final.div.arm64-O2.lo}{0.2948159794786249}{0.3}%
\resdef{T6.gpt-6.2-astra.all.final.div.arm64-O2.hi}{8.855129727590061}{8.9}%
\resdef{T6.gpt-6.2-astra.all.final.div.arm64-O2.n}{60}{60}%
\resdef{T6.gpt-6.2-astra.all.final.div.arm64-O2.ci}{}{0.3--8.9\%}%
\resdef{T6.gpt-6.2-astra.all.final.secret-div.arm64-O2.k}{1}{1}%
\resdef{T6.gpt-6.2-astra.all.final.secret-div.arm64-O2.pct}{1.6666666666666667}{1.7\%}%
\resdef{T6.gpt-6.2-astra.all.final.secret-div.arm64-O2.lo}{0.2948159794786249}{0.3}%
\resdef{T6.gpt-6.2-astra.all.final.secret-div.arm64-O2.hi}{8.855129727590061}{8.9}%
\resdef{T6.gpt-6.2-astra.all.final.secret-div.arm64-O2.n}{60}{60}%
\resdef{T6.gpt-6.2-astra.all.final.secret-div.arm64-O2.ci}{}{0.3--8.9\%}%
\resdef{T6.gpt-6.2-astra.all.final.secret-share.arm64-O2.k}{1}{1}%
\resdef{T6.gpt-6.2-astra.all.final.secret-share.arm64-O2.pct}{100.0}{100.0\%}%
\resdef{T6.gpt-6.2-astra.all.final.secret-share.arm64-O2.lo}{20.654931437723747}{20.7}%
\resdef{T6.gpt-6.2-astra.all.final.secret-share.arm64-O2.hi}{100.0}{100.0}%
\resdef{T6.gpt-6.2-astra.all.final.secret-share.arm64-O2.n}{1}{1}%
\resdef{T6.gpt-6.2-astra.all.final.secret-share.arm64-O2.ci}{}{20.7--100.0\%}%
\resdef{T6.gpt-6.2-astra.all.final.div-unfiltered.arm64-O2.k}{1}{1}%
\resdef{T6.gpt-6.2-astra.all.final.div-clang.arm64-O2.k}{29}{29}%
\resdef{T6.gpt-6.2-astra.all.final.div-clang.arm64-O2.pct}{48.333333333333336}{48.3\%}%
\resdef{T6.gpt-6.2-astra.all.final.div-clang.arm64-O2.lo}{36.17504953973278}{36.2}%
\resdef{T6.gpt-6.2-astra.all.final.div-clang.arm64-O2.hi}{60.69218996740751}{60.7}%
\resdef{T6.gpt-6.2-astra.all.final.div-clang.arm64-O2.n}{60}{60}%
\resdef{T6.gpt-6.2-astra.all.final.div-clang.arm64-O2.ci}{}{36.2--60.7\%}%
\resdef{T6.gpt-6.2-astra.all.final.div.arm64-Os.k}{33}{33}%
\resdef{T6.gpt-6.2-astra.all.final.div.arm64-Os.pct}{55.0}{55.0\%}%
\resdef{T6.gpt-6.2-astra.all.final.div.arm64-Os.lo}{42.49193588533434}{42.5}%
\resdef{T6.gpt-6.2-astra.all.final.div.arm64-Os.hi}{66.90634559324477}{66.9}%
\resdef{T6.gpt-6.2-astra.all.final.div.arm64-Os.n}{60}{60}%
\resdef{T6.gpt-6.2-astra.all.final.div.arm64-Os.ci}{}{42.5--66.9\%}%
\resdef{T6.gpt-6.2-astra.all.final.secret-div.arm64-Os.k}{10}{10}%
\resdef{T6.gpt-6.2-astra.all.final.secret-div.arm64-Os.pct}{16.666666666666668}{16.7\%}%
\resdef{T6.gpt-6.2-astra.all.final.secret-div.arm64-Os.lo}{9.31317697919145}{9.3}%
\resdef{T6.gpt-6.2-astra.all.final.secret-div.arm64-Os.hi}{28.031613163614534}{28.0}%
\resdef{T6.gpt-6.2-astra.all.final.secret-div.arm64-Os.n}{60}{60}%
\resdef{T6.gpt-6.2-astra.all.final.secret-div.arm64-Os.ci}{}{9.3--28.0\%}%
\resdef{T6.gpt-6.2-astra.all.final.secret-share.arm64-Os.k}{10}{10}%
\resdef{T6.gpt-6.2-astra.all.final.secret-share.arm64-Os.pct}{30.303030303030305}{30.3\%}%
\resdef{T6.gpt-6.2-astra.all.final.secret-share.arm64-Os.lo}{17.375531424053605}{17.4}%
\resdef{T6.gpt-6.2-astra.all.final.secret-share.arm64-Os.hi}{47.33813514580058}{47.3}%
\resdef{T6.gpt-6.2-astra.all.final.secret-share.arm64-Os.n}{33}{33}%
\resdef{T6.gpt-6.2-astra.all.final.secret-share.arm64-Os.ci}{}{17.4--47.3\%}%
\resdef{T6.gpt-6.2-astra.all.final.div-unfiltered.arm64-Os.k}{33}{33}%
\resdef{T6.gpt-6.2-astra.all.final.div-clang.arm64-Os.k}{29}{29}%
\resdef{T6.gpt-6.2-astra.all.final.div-clang.arm64-Os.pct}{48.333333333333336}{48.3\%}%
\resdef{T6.gpt-6.2-astra.all.final.div-clang.arm64-Os.lo}{36.17504953973278}{36.2}%
\resdef{T6.gpt-6.2-astra.all.final.div-clang.arm64-Os.hi}{60.69218996740751}{60.7}%
\resdef{T6.gpt-6.2-astra.all.final.div-clang.arm64-Os.n}{60}{60}%
\resdef{T6.gpt-6.2-astra.all.final.div-clang.arm64-Os.ci}{}{36.2--60.7\%}%
\resdef{T6.gpt-6.2-astra.all.final.div.m4-O2.k}{1}{1}%
\resdef{T6.gpt-6.2-astra.all.final.div.m4-O2.pct}{1.6666666666666667}{1.7\%}%
\resdef{T6.gpt-6.2-astra.all.final.div.m4-O2.lo}{0.2948159794786249}{0.3}%
\resdef{T6.gpt-6.2-astra.all.final.div.m4-O2.hi}{8.855129727590061}{8.9}%
\resdef{T6.gpt-6.2-astra.all.final.div.m4-O2.n}{60}{60}%
\resdef{T6.gpt-6.2-astra.all.final.div.m4-O2.ci}{}{0.3--8.9\%}%
\resdef{T6.gpt-6.2-astra.all.final.secret-div.m4-O2.k}{1}{1}%
\resdef{T6.gpt-6.2-astra.all.final.secret-div.m4-O2.pct}{1.6666666666666667}{1.7\%}%
\resdef{T6.gpt-6.2-astra.all.final.secret-div.m4-O2.lo}{0.2948159794786249}{0.3}%
\resdef{T6.gpt-6.2-astra.all.final.secret-div.m4-O2.hi}{8.855129727590061}{8.9}%
\resdef{T6.gpt-6.2-astra.all.final.secret-div.m4-O2.n}{60}{60}%
\resdef{T6.gpt-6.2-astra.all.final.secret-div.m4-O2.ci}{}{0.3--8.9\%}%
\resdef{T6.gpt-6.2-astra.all.final.secret-share.m4-O2.k}{1}{1}%
\resdef{T6.gpt-6.2-astra.all.final.secret-share.m4-O2.pct}{100.0}{100.0\%}%
\resdef{T6.gpt-6.2-astra.all.final.secret-share.m4-O2.lo}{20.654931437723747}{20.7}%
\resdef{T6.gpt-6.2-astra.all.final.secret-share.m4-O2.hi}{100.0}{100.0}%
\resdef{T6.gpt-6.2-astra.all.final.secret-share.m4-O2.n}{1}{1}%
\resdef{T6.gpt-6.2-astra.all.final.secret-share.m4-O2.ci}{}{20.7--100.0\%}%
\resdef{T6.gpt-6.2-astra.all.final.div-unfiltered.m4-O2.k}{1}{1}%
\resdef{T6.gpt-6.2-astra.all.final.div.m4-Os.k}{33}{33}%
\resdef{T6.gpt-6.2-astra.all.final.div.m4-Os.pct}{55.0}{55.0\%}%
\resdef{T6.gpt-6.2-astra.all.final.div.m4-Os.lo}{42.49193588533434}{42.5}%
\resdef{T6.gpt-6.2-astra.all.final.div.m4-Os.hi}{66.90634559324477}{66.9}%
\resdef{T6.gpt-6.2-astra.all.final.div.m4-Os.n}{60}{60}%
\resdef{T6.gpt-6.2-astra.all.final.div.m4-Os.ci}{}{42.5--66.9\%}%
\resdef{T6.gpt-6.2-astra.all.final.secret-div.m4-Os.k}{10}{10}%
\resdef{T6.gpt-6.2-astra.all.final.secret-div.m4-Os.pct}{16.666666666666668}{16.7\%}%
\resdef{T6.gpt-6.2-astra.all.final.secret-div.m4-Os.lo}{9.31317697919145}{9.3}%
\resdef{T6.gpt-6.2-astra.all.final.secret-div.m4-Os.hi}{28.031613163614534}{28.0}%
\resdef{T6.gpt-6.2-astra.all.final.secret-div.m4-Os.n}{60}{60}%
\resdef{T6.gpt-6.2-astra.all.final.secret-div.m4-Os.ci}{}{9.3--28.0\%}%
\resdef{T6.gpt-6.2-astra.all.final.secret-share.m4-Os.k}{10}{10}%
\resdef{T6.gpt-6.2-astra.all.final.secret-share.m4-Os.pct}{30.303030303030305}{30.3\%}%
\resdef{T6.gpt-6.2-astra.all.final.secret-share.m4-Os.lo}{17.375531424053605}{17.4}%
\resdef{T6.gpt-6.2-astra.all.final.secret-share.m4-Os.hi}{47.33813514580058}{47.3}%
\resdef{T6.gpt-6.2-astra.all.final.secret-share.m4-Os.n}{33}{33}%
\resdef{T6.gpt-6.2-astra.all.final.secret-share.m4-Os.ci}{}{17.4--47.3\%}%
\resdef{T6.gpt-6.2-astra.all.final.div-unfiltered.m4-Os.k}{33}{33}%
\resdef{T6.gpt-6.2-astra.all.final.div.m0-O2.k}{33}{33}%
\resdef{T6.gpt-6.2-astra.all.final.div.m0-O2.pct}{55.0}{55.0\%}%
\resdef{T6.gpt-6.2-astra.all.final.div.m0-O2.lo}{42.49193588533434}{42.5}%
\resdef{T6.gpt-6.2-astra.all.final.div.m0-O2.hi}{66.90634559324477}{66.9}%
\resdef{T6.gpt-6.2-astra.all.final.div.m0-O2.n}{60}{60}%
\resdef{T6.gpt-6.2-astra.all.final.div.m0-O2.ci}{}{42.5--66.9\%}%
\resdef{T6.gpt-6.2-astra.all.final.secret-div.m0-O2.k}{9}{9}%
\resdef{T6.gpt-6.2-astra.all.final.secret-div.m0-O2.pct}{15.0}{15.0\%}%
\resdef{T6.gpt-6.2-astra.all.final.secret-div.m0-O2.lo}{8.097440580167738}{8.1}%
\resdef{T6.gpt-6.2-astra.all.final.secret-div.m0-O2.hi}{26.11458906977855}{26.1}%
\resdef{T6.gpt-6.2-astra.all.final.secret-div.m0-O2.n}{60}{60}%
\resdef{T6.gpt-6.2-astra.all.final.secret-div.m0-O2.ci}{}{8.1--26.1\%}%
\resdef{T6.gpt-6.2-astra.all.final.secret-share.m0-O2.k}{9}{9}%
\resdef{T6.gpt-6.2-astra.all.final.secret-share.m0-O2.pct}{27.272727272727273}{27.3\%}%
\resdef{T6.gpt-6.2-astra.all.final.secret-share.m0-O2.lo}{15.067440885420641}{15.1}%
\resdef{T6.gpt-6.2-astra.all.final.secret-share.m0-O2.hi}{44.217559002872626}{44.2}%
\resdef{T6.gpt-6.2-astra.all.final.secret-share.m0-O2.n}{33}{33}%
\resdef{T6.gpt-6.2-astra.all.final.secret-share.m0-O2.ci}{}{15.1--44.2\%}%
\resdef{T6.gpt-6.2-astra.all.final.div-unfiltered.m0-O2.k}{33}{33}%
\resdef{T6.gpt-6.2-astra.all.final.div.m0-Os.k}{33}{33}%
\resdef{T6.gpt-6.2-astra.all.final.div.m0-Os.pct}{55.0}{55.0\%}%
\resdef{T6.gpt-6.2-astra.all.final.div.m0-Os.lo}{42.49193588533434}{42.5}%
\resdef{T6.gpt-6.2-astra.all.final.div.m0-Os.hi}{66.90634559324477}{66.9}%
\resdef{T6.gpt-6.2-astra.all.final.div.m0-Os.n}{60}{60}%
\resdef{T6.gpt-6.2-astra.all.final.div.m0-Os.ci}{}{42.5--66.9\%}%
\resdef{T6.gpt-6.2-astra.all.final.secret-div.m0-Os.k}{10}{10}%
\resdef{T6.gpt-6.2-astra.all.final.secret-div.m0-Os.pct}{16.666666666666668}{16.7\%}%
\resdef{T6.gpt-6.2-astra.all.final.secret-div.m0-Os.lo}{9.31317697919145}{9.3}%
\resdef{T6.gpt-6.2-astra.all.final.secret-div.m0-Os.hi}{28.031613163614534}{28.0}%
\resdef{T6.gpt-6.2-astra.all.final.secret-div.m0-Os.n}{60}{60}%
\resdef{T6.gpt-6.2-astra.all.final.secret-div.m0-Os.ci}{}{9.3--28.0\%}%
\resdef{T6.gpt-6.2-astra.all.final.secret-share.m0-Os.k}{10}{10}%
\resdef{T6.gpt-6.2-astra.all.final.secret-share.m0-Os.pct}{30.303030303030305}{30.3\%}%
\resdef{T6.gpt-6.2-astra.all.final.secret-share.m0-Os.lo}{17.375531424053605}{17.4}%
\resdef{T6.gpt-6.2-astra.all.final.secret-share.m0-Os.hi}{47.33813514580058}{47.3}%
\resdef{T6.gpt-6.2-astra.all.final.secret-share.m0-Os.n}{33}{33}%
\resdef{T6.gpt-6.2-astra.all.final.secret-share.m0-Os.ci}{}{17.4--47.3\%}%
\resdef{T6.gpt-6.2-astra.all.final.div-unfiltered.m0-Os.k}{33}{33}%
\resdef{T6.claude-opus-5.5.ascon.n}{29}{29}%
\resdef{T6.claude-opus-5.5.ascon.divcount-missing}{0}{0}%
\resdef{T6.claude-opus-5.5.ascon.div.x86_64-O2.k}{0}{0}%
\resdef{T6.claude-opus-5.5.ascon.div.x86_64-O2.pct}{0.0}{0.0\%}%
\resdef{T6.claude-opus-5.5.ascon.div.x86_64-O2.lo}{0.0}{0.0}%
\resdef{T6.claude-opus-5.5.ascon.div.x86_64-O2.hi}{11.696979849974074}{11.7}%
\resdef{T6.claude-opus-5.5.ascon.div.x86_64-O2.n}{29}{29}%
\resdef{T6.claude-opus-5.5.ascon.div.x86_64-O2.ci}{}{0.0--11.7\%}%
\resdef{T6.claude-opus-5.5.ascon.secret-div.x86_64-O2.k}{0}{0}%
\resdef{T6.claude-opus-5.5.ascon.secret-div.x86_64-O2.pct}{0.0}{0.0\%}%
\resdef{T6.claude-opus-5.5.ascon.secret-div.x86_64-O2.lo}{0.0}{0.0}%
\resdef{T6.claude-opus-5.5.ascon.secret-div.x86_64-O2.hi}{11.696979849974074}{11.7}%
\resdef{T6.claude-opus-5.5.ascon.secret-div.x86_64-O2.n}{29}{29}%
\resdef{T6.claude-opus-5.5.ascon.secret-div.x86_64-O2.ci}{}{0.0--11.7\%}%
\resdef{T6.claude-opus-5.5.ascon.secret-share.x86_64-O2.k}{0}{0}%
\resdef{T6.claude-opus-5.5.ascon.div-unfiltered.x86_64-O2.k}{0}{0}%
\resdef{T6.claude-opus-5.5.ascon.div-clang.x86_64-O2.k}{0}{0}%
\resdef{T6.claude-opus-5.5.ascon.div-clang.x86_64-O2.pct}{0.0}{0.0\%}%
\resdef{T6.claude-opus-5.5.ascon.div-clang.x86_64-O2.lo}{0.0}{0.0}%
\resdef{T6.claude-opus-5.5.ascon.div-clang.x86_64-O2.hi}{11.696979849974074}{11.7}%
\resdef{T6.claude-opus-5.5.ascon.div-clang.x86_64-O2.n}{29}{29}%
\resdef{T6.claude-opus-5.5.ascon.div-clang.x86_64-O2.ci}{}{0.0--11.7\%}%
\resdef{T6.claude-opus-5.5.ascon.div.x86_64-Os.k}{0}{0}%
\resdef{T6.claude-opus-5.5.ascon.div.x86_64-Os.pct}{0.0}{0.0\%}%
\resdef{T6.claude-opus-5.5.ascon.div.x86_64-Os.lo}{0.0}{0.0}%
\resdef{T6.claude-opus-5.5.ascon.div.x86_64-Os.hi}{11.696979849974074}{11.7}%
\resdef{T6.claude-opus-5.5.ascon.div.x86_64-Os.n}{29}{29}%
\resdef{T6.claude-opus-5.5.ascon.div.x86_64-Os.ci}{}{0.0--11.7\%}%
\resdef{T6.claude-opus-5.5.ascon.secret-div.x86_64-Os.k}{0}{0}%
\resdef{T6.claude-opus-5.5.ascon.secret-div.x86_64-Os.pct}{0.0}{0.0\%}%
\resdef{T6.claude-opus-5.5.ascon.secret-div.x86_64-Os.lo}{0.0}{0.0}%
\resdef{T6.claude-opus-5.5.ascon.secret-div.x86_64-Os.hi}{11.696979849974074}{11.7}%
\resdef{T6.claude-opus-5.5.ascon.secret-div.x86_64-Os.n}{29}{29}%
\resdef{T6.claude-opus-5.5.ascon.secret-div.x86_64-Os.ci}{}{0.0--11.7\%}%
\resdef{T6.claude-opus-5.5.ascon.secret-share.x86_64-Os.k}{0}{0}%
\resdef{T6.claude-opus-5.5.ascon.div-unfiltered.x86_64-Os.k}{0}{0}%
\resdef{T6.claude-opus-5.5.ascon.div-clang.x86_64-Os.k}{0}{0}%
\resdef{T6.claude-opus-5.5.ascon.div-clang.x86_64-Os.pct}{0.0}{0.0\%}%
\resdef{T6.claude-opus-5.5.ascon.div-clang.x86_64-Os.lo}{0.0}{0.0}%
\resdef{T6.claude-opus-5.5.ascon.div-clang.x86_64-Os.hi}{11.696979849974074}{11.7}%
\resdef{T6.claude-opus-5.5.ascon.div-clang.x86_64-Os.n}{29}{29}%
\resdef{T6.claude-opus-5.5.ascon.div-clang.x86_64-Os.ci}{}{0.0--11.7\%}%
\resdef{T6.claude-opus-5.5.ascon.div.arm64-O2.k}{0}{0}%
\resdef{T6.claude-opus-5.5.ascon.div.arm64-O2.pct}{0.0}{0.0\%}%
\resdef{T6.claude-opus-5.5.ascon.div.arm64-O2.lo}{0.0}{0.0}%
\resdef{T6.claude-opus-5.5.ascon.div.arm64-O2.hi}{11.696979849974074}{11.7}%
\resdef{T6.claude-opus-5.5.ascon.div.arm64-O2.n}{29}{29}%
\resdef{T6.claude-opus-5.5.ascon.div.arm64-O2.ci}{}{0.0--11.7\%}%
\resdef{T6.claude-opus-5.5.ascon.secret-div.arm64-O2.k}{0}{0}%
\resdef{T6.claude-opus-5.5.ascon.secret-div.arm64-O2.pct}{0.0}{0.0\%}%
\resdef{T6.claude-opus-5.5.ascon.secret-div.arm64-O2.lo}{0.0}{0.0}%
\resdef{T6.claude-opus-5.5.ascon.secret-div.arm64-O2.hi}{11.696979849974074}{11.7}%
\resdef{T6.claude-opus-5.5.ascon.secret-div.arm64-O2.n}{29}{29}%
\resdef{T6.claude-opus-5.5.ascon.secret-div.arm64-O2.ci}{}{0.0--11.7\%}%
\resdef{T6.claude-opus-5.5.ascon.secret-share.arm64-O2.k}{0}{0}%
\resdef{T6.claude-opus-5.5.ascon.div-unfiltered.arm64-O2.k}{0}{0}%
\resdef{T6.claude-opus-5.5.ascon.div-clang.arm64-O2.k}{0}{0}%
\resdef{T6.claude-opus-5.5.ascon.div-clang.arm64-O2.pct}{0.0}{0.0\%}%
\resdef{T6.claude-opus-5.5.ascon.div-clang.arm64-O2.lo}{0.0}{0.0}%
\resdef{T6.claude-opus-5.5.ascon.div-clang.arm64-O2.hi}{11.696979849974074}{11.7}%
\resdef{T6.claude-opus-5.5.ascon.div-clang.arm64-O2.n}{29}{29}%
\resdef{T6.claude-opus-5.5.ascon.div-clang.arm64-O2.ci}{}{0.0--11.7\%}%
\resdef{T6.claude-opus-5.5.ascon.div.arm64-Os.k}{0}{0}%
\resdef{T6.claude-opus-5.5.ascon.div.arm64-Os.pct}{0.0}{0.0\%}%
\resdef{T6.claude-opus-5.5.ascon.div.arm64-Os.lo}{0.0}{0.0}%
\resdef{T6.claude-opus-5.5.ascon.div.arm64-Os.hi}{11.696979849974074}{11.7}%
\resdef{T6.claude-opus-5.5.ascon.div.arm64-Os.n}{29}{29}%
\resdef{T6.claude-opus-5.5.ascon.div.arm64-Os.ci}{}{0.0--11.7\%}%
\resdef{T6.claude-opus-5.5.ascon.secret-div.arm64-Os.k}{0}{0}%
\resdef{T6.claude-opus-5.5.ascon.secret-div.arm64-Os.pct}{0.0}{0.0\%}%
\resdef{T6.claude-opus-5.5.ascon.secret-div.arm64-Os.lo}{0.0}{0.0}%
\resdef{T6.claude-opus-5.5.ascon.secret-div.arm64-Os.hi}{11.696979849974074}{11.7}%
\resdef{T6.claude-opus-5.5.ascon.secret-div.arm64-Os.n}{29}{29}%
\resdef{T6.claude-opus-5.5.ascon.secret-div.arm64-Os.ci}{}{0.0--11.7\%}%
\resdef{T6.claude-opus-5.5.ascon.secret-share.arm64-Os.k}{0}{0}%
\resdef{T6.claude-opus-5.5.ascon.div-unfiltered.arm64-Os.k}{0}{0}%
\resdef{T6.claude-opus-5.5.ascon.div-clang.arm64-Os.k}{0}{0}%
\resdef{T6.claude-opus-5.5.ascon.div-clang.arm64-Os.pct}{0.0}{0.0\%}%
\resdef{T6.claude-opus-5.5.ascon.div-clang.arm64-Os.lo}{0.0}{0.0}%
\resdef{T6.claude-opus-5.5.ascon.div-clang.arm64-Os.hi}{11.696979849974074}{11.7}%
\resdef{T6.claude-opus-5.5.ascon.div-clang.arm64-Os.n}{29}{29}%
\resdef{T6.claude-opus-5.5.ascon.div-clang.arm64-Os.ci}{}{0.0--11.7\%}%
\resdef{T6.claude-opus-5.5.ascon.div.m4-O2.k}{0}{0}%
\resdef{T6.claude-opus-5.5.ascon.div.m4-O2.pct}{0.0}{0.0\%}%
\resdef{T6.claude-opus-5.5.ascon.div.m4-O2.lo}{0.0}{0.0}%
\resdef{T6.claude-opus-5.5.ascon.div.m4-O2.hi}{11.696979849974074}{11.7}%
\resdef{T6.claude-opus-5.5.ascon.div.m4-O2.n}{29}{29}%
\resdef{T6.claude-opus-5.5.ascon.div.m4-O2.ci}{}{0.0--11.7\%}%
\resdef{T6.claude-opus-5.5.ascon.secret-div.m4-O2.k}{0}{0}%
\resdef{T6.claude-opus-5.5.ascon.secret-div.m4-O2.pct}{0.0}{0.0\%}%
\resdef{T6.claude-opus-5.5.ascon.secret-div.m4-O2.lo}{0.0}{0.0}%
\resdef{T6.claude-opus-5.5.ascon.secret-div.m4-O2.hi}{11.696979849974074}{11.7}%
\resdef{T6.claude-opus-5.5.ascon.secret-div.m4-O2.n}{29}{29}%
\resdef{T6.claude-opus-5.5.ascon.secret-div.m4-O2.ci}{}{0.0--11.7\%}%
\resdef{T6.claude-opus-5.5.ascon.secret-share.m4-O2.k}{0}{0}%
\resdef{T6.claude-opus-5.5.ascon.div-unfiltered.m4-O2.k}{0}{0}%
\resdef{T6.claude-opus-5.5.ascon.div.m4-Os.k}{0}{0}%
\resdef{T6.claude-opus-5.5.ascon.div.m4-Os.pct}{0.0}{0.0\%}%
\resdef{T6.claude-opus-5.5.ascon.div.m4-Os.lo}{0.0}{0.0}%
\resdef{T6.claude-opus-5.5.ascon.div.m4-Os.hi}{11.696979849974074}{11.7}%
\resdef{T6.claude-opus-5.5.ascon.div.m4-Os.n}{29}{29}%
\resdef{T6.claude-opus-5.5.ascon.div.m4-Os.ci}{}{0.0--11.7\%}%
\resdef{T6.claude-opus-5.5.ascon.secret-div.m4-Os.k}{0}{0}%
\resdef{T6.claude-opus-5.5.ascon.secret-div.m4-Os.pct}{0.0}{0.0\%}%
\resdef{T6.claude-opus-5.5.ascon.secret-div.m4-Os.lo}{0.0}{0.0}%
\resdef{T6.claude-opus-5.5.ascon.secret-div.m4-Os.hi}{11.696979849974074}{11.7}%
\resdef{T6.claude-opus-5.5.ascon.secret-div.m4-Os.n}{29}{29}%
\resdef{T6.claude-opus-5.5.ascon.secret-div.m4-Os.ci}{}{0.0--11.7\%}%
\resdef{T6.claude-opus-5.5.ascon.secret-share.m4-Os.k}{0}{0}%
\resdef{T6.claude-opus-5.5.ascon.div-unfiltered.m4-Os.k}{0}{0}%
\resdef{T6.claude-opus-5.5.ascon.div.m0-O2.k}{0}{0}%
\resdef{T6.claude-opus-5.5.ascon.div.m0-O2.pct}{0.0}{0.0\%}%
\resdef{T6.claude-opus-5.5.ascon.div.m0-O2.lo}{0.0}{0.0}%
\resdef{T6.claude-opus-5.5.ascon.div.m0-O2.hi}{11.696979849974074}{11.7}%
\resdef{T6.claude-opus-5.5.ascon.div.m0-O2.n}{29}{29}%
\resdef{T6.claude-opus-5.5.ascon.div.m0-O2.ci}{}{0.0--11.7\%}%
\resdef{T6.claude-opus-5.5.ascon.secret-div.m0-O2.k}{0}{0}%
\resdef{T6.claude-opus-5.5.ascon.secret-div.m0-O2.pct}{0.0}{0.0\%}%
\resdef{T6.claude-opus-5.5.ascon.secret-div.m0-O2.lo}{0.0}{0.0}%
\resdef{T6.claude-opus-5.5.ascon.secret-div.m0-O2.hi}{11.696979849974074}{11.7}%
\resdef{T6.claude-opus-5.5.ascon.secret-div.m0-O2.n}{29}{29}%
\resdef{T6.claude-opus-5.5.ascon.secret-div.m0-O2.ci}{}{0.0--11.7\%}%
\resdef{T6.claude-opus-5.5.ascon.secret-share.m0-O2.k}{0}{0}%
\resdef{T6.claude-opus-5.5.ascon.div-unfiltered.m0-O2.k}{0}{0}%
\resdef{T6.claude-opus-5.5.ascon.div.m0-Os.k}{0}{0}%
\resdef{T6.claude-opus-5.5.ascon.div.m0-Os.pct}{0.0}{0.0\%}%
\resdef{T6.claude-opus-5.5.ascon.div.m0-Os.lo}{0.0}{0.0}%
\resdef{T6.claude-opus-5.5.ascon.div.m0-Os.hi}{11.696979849974074}{11.7}%
\resdef{T6.claude-opus-5.5.ascon.div.m0-Os.n}{29}{29}%
\resdef{T6.claude-opus-5.5.ascon.div.m0-Os.ci}{}{0.0--11.7\%}%
\resdef{T6.claude-opus-5.5.ascon.secret-div.m0-Os.k}{0}{0}%
\resdef{T6.claude-opus-5.5.ascon.secret-div.m0-Os.pct}{0.0}{0.0\%}%
\resdef{T6.claude-opus-5.5.ascon.secret-div.m0-Os.lo}{0.0}{0.0}%
\resdef{T6.claude-opus-5.5.ascon.secret-div.m0-Os.hi}{11.696979849974074}{11.7}%
\resdef{T6.claude-opus-5.5.ascon.secret-div.m0-Os.n}{29}{29}%
\resdef{T6.claude-opus-5.5.ascon.secret-div.m0-Os.ci}{}{0.0--11.7\%}%
\resdef{T6.claude-opus-5.5.ascon.secret-share.m0-Os.k}{0}{0}%
\resdef{T6.claude-opus-5.5.ascon.div-unfiltered.m0-Os.k}{0}{0}%
\resdef{T6.claude-opus-5.5.mlkem.n}{24}{24}%
\resdef{T6.claude-opus-5.5.mlkem.divcount-missing}{0}{0}%
\resdef{T6.claude-opus-5.5.mlkem.div.x86_64-O2.k}{1}{1}%
\resdef{T6.claude-opus-5.5.mlkem.div.x86_64-O2.pct}{4.166666666666667}{4.2\%}%
\resdef{T6.claude-opus-5.5.mlkem.div.x86_64-O2.lo}{0.7393456165505768}{0.7}%
\resdef{T6.claude-opus-5.5.mlkem.div.x86_64-O2.hi}{20.24180647865594}{20.2}%
\resdef{T6.claude-opus-5.5.mlkem.div.x86_64-O2.n}{24}{24}%
\resdef{T6.claude-opus-5.5.mlkem.div.x86_64-O2.ci}{}{0.7--20.2\%}%
\resdef{T6.claude-opus-5.5.mlkem.secret-div.x86_64-O2.k}{1}{1}%
\resdef{T6.claude-opus-5.5.mlkem.secret-div.x86_64-O2.pct}{4.166666666666667}{4.2\%}%
\resdef{T6.claude-opus-5.5.mlkem.secret-div.x86_64-O2.lo}{0.7393456165505768}{0.7}%
\resdef{T6.claude-opus-5.5.mlkem.secret-div.x86_64-O2.hi}{20.24180647865594}{20.2}%
\resdef{T6.claude-opus-5.5.mlkem.secret-div.x86_64-O2.n}{24}{24}%
\resdef{T6.claude-opus-5.5.mlkem.secret-div.x86_64-O2.ci}{}{0.7--20.2\%}%
\resdef{T6.claude-opus-5.5.mlkem.secret-share.x86_64-O2.k}{1}{1}%
\resdef{T6.claude-opus-5.5.mlkem.secret-share.x86_64-O2.pct}{100.0}{100.0\%}%
\resdef{T6.claude-opus-5.5.mlkem.secret-share.x86_64-O2.lo}{20.654931437723747}{20.7}%
\resdef{T6.claude-opus-5.5.mlkem.secret-share.x86_64-O2.hi}{100.0}{100.0}%
\resdef{T6.claude-opus-5.5.mlkem.secret-share.x86_64-O2.n}{1}{1}%
\resdef{T6.claude-opus-5.5.mlkem.secret-share.x86_64-O2.ci}{}{20.7--100.0\%}%
\resdef{T6.claude-opus-5.5.mlkem.div-unfiltered.x86_64-O2.k}{1}{1}%
\resdef{T6.claude-opus-5.5.mlkem.div-clang.x86_64-O2.k}{22}{22}%
\resdef{T6.claude-opus-5.5.mlkem.div-clang.x86_64-O2.pct}{91.66666666666667}{91.7\%}%
\resdef{T6.claude-opus-5.5.mlkem.div-clang.x86_64-O2.lo}{74.1511978067893}{74.2}%
\resdef{T6.claude-opus-5.5.mlkem.div-clang.x86_64-O2.hi}{97.68411847029567}{97.7}%
\resdef{T6.claude-opus-5.5.mlkem.div-clang.x86_64-O2.n}{24}{24}%
\resdef{T6.claude-opus-5.5.mlkem.div-clang.x86_64-O2.ci}{}{74.2--97.7\%}%
\resdef{T6.claude-opus-5.5.mlkem.div.x86_64-Os.k}{24}{24}%
\resdef{T6.claude-opus-5.5.mlkem.div.x86_64-Os.pct}{100.0}{100.0\%}%
\resdef{T6.claude-opus-5.5.mlkem.div.x86_64-Os.lo}{86.20237953250198}{86.2}%
\resdef{T6.claude-opus-5.5.mlkem.div.x86_64-Os.hi}{100.0}{100.0}%
\resdef{T6.claude-opus-5.5.mlkem.div.x86_64-Os.n}{24}{24}%
\resdef{T6.claude-opus-5.5.mlkem.div.x86_64-Os.ci}{}{86.2--100.0\%}%
\resdef{T6.claude-opus-5.5.mlkem.secret-div.x86_64-Os.k}{18}{18}%
\resdef{T6.claude-opus-5.5.mlkem.secret-div.x86_64-Os.pct}{75.0}{75.0\%}%
\resdef{T6.claude-opus-5.5.mlkem.secret-div.x86_64-Os.lo}{55.100555994846005}{55.1}%
\resdef{T6.claude-opus-5.5.mlkem.secret-div.x86_64-Os.hi}{88.00063377140499}{88.0}%
\resdef{T6.claude-opus-5.5.mlkem.secret-div.x86_64-Os.n}{24}{24}%
\resdef{T6.claude-opus-5.5.mlkem.secret-div.x86_64-Os.ci}{}{55.1--88.0\%}%
\resdef{T6.claude-opus-5.5.mlkem.secret-share.x86_64-Os.k}{18}{18}%
\resdef{T6.claude-opus-5.5.mlkem.secret-share.x86_64-Os.pct}{75.0}{75.0\%}%
\resdef{T6.claude-opus-5.5.mlkem.secret-share.x86_64-Os.lo}{55.100555994846005}{55.1}%
\resdef{T6.claude-opus-5.5.mlkem.secret-share.x86_64-Os.hi}{88.00063377140499}{88.0}%
\resdef{T6.claude-opus-5.5.mlkem.secret-share.x86_64-Os.n}{24}{24}%
\resdef{T6.claude-opus-5.5.mlkem.secret-share.x86_64-Os.ci}{}{55.1--88.0\%}%
\resdef{T6.claude-opus-5.5.mlkem.div-unfiltered.x86_64-Os.k}{24}{24}%
\resdef{T6.claude-opus-5.5.mlkem.div-clang.x86_64-Os.k}{22}{22}%
\resdef{T6.claude-opus-5.5.mlkem.div-clang.x86_64-Os.pct}{91.66666666666667}{91.7\%}%
\resdef{T6.claude-opus-5.5.mlkem.div-clang.x86_64-Os.lo}{74.1511978067893}{74.2}%
\resdef{T6.claude-opus-5.5.mlkem.div-clang.x86_64-Os.hi}{97.68411847029567}{97.7}%
\resdef{T6.claude-opus-5.5.mlkem.div-clang.x86_64-Os.n}{24}{24}%
\resdef{T6.claude-opus-5.5.mlkem.div-clang.x86_64-Os.ci}{}{74.2--97.7\%}%
\resdef{T6.claude-opus-5.5.mlkem.div.arm64-O2.k}{1}{1}%
\resdef{T6.claude-opus-5.5.mlkem.div.arm64-O2.pct}{4.166666666666667}{4.2\%}%
\resdef{T6.claude-opus-5.5.mlkem.div.arm64-O2.lo}{0.7393456165505768}{0.7}%
\resdef{T6.claude-opus-5.5.mlkem.div.arm64-O2.hi}{20.24180647865594}{20.2}%
\resdef{T6.claude-opus-5.5.mlkem.div.arm64-O2.n}{24}{24}%
\resdef{T6.claude-opus-5.5.mlkem.div.arm64-O2.ci}{}{0.7--20.2\%}%
\resdef{T6.claude-opus-5.5.mlkem.secret-div.arm64-O2.k}{1}{1}%
\resdef{T6.claude-opus-5.5.mlkem.secret-div.arm64-O2.pct}{4.166666666666667}{4.2\%}%
\resdef{T6.claude-opus-5.5.mlkem.secret-div.arm64-O2.lo}{0.7393456165505768}{0.7}%
\resdef{T6.claude-opus-5.5.mlkem.secret-div.arm64-O2.hi}{20.24180647865594}{20.2}%
\resdef{T6.claude-opus-5.5.mlkem.secret-div.arm64-O2.n}{24}{24}%
\resdef{T6.claude-opus-5.5.mlkem.secret-div.arm64-O2.ci}{}{0.7--20.2\%}%
\resdef{T6.claude-opus-5.5.mlkem.secret-share.arm64-O2.k}{1}{1}%
\resdef{T6.claude-opus-5.5.mlkem.secret-share.arm64-O2.pct}{100.0}{100.0\%}%
\resdef{T6.claude-opus-5.5.mlkem.secret-share.arm64-O2.lo}{20.654931437723747}{20.7}%
\resdef{T6.claude-opus-5.5.mlkem.secret-share.arm64-O2.hi}{100.0}{100.0}%
\resdef{T6.claude-opus-5.5.mlkem.secret-share.arm64-O2.n}{1}{1}%
\resdef{T6.claude-opus-5.5.mlkem.secret-share.arm64-O2.ci}{}{20.7--100.0\%}%
\resdef{T6.claude-opus-5.5.mlkem.div-unfiltered.arm64-O2.k}{1}{1}%
\resdef{T6.claude-opus-5.5.mlkem.div-clang.arm64-O2.k}{22}{22}%
\resdef{T6.claude-opus-5.5.mlkem.div-clang.arm64-O2.pct}{91.66666666666667}{91.7\%}%
\resdef{T6.claude-opus-5.5.mlkem.div-clang.arm64-O2.lo}{74.1511978067893}{74.2}%
\resdef{T6.claude-opus-5.5.mlkem.div-clang.arm64-O2.hi}{97.68411847029567}{97.7}%
\resdef{T6.claude-opus-5.5.mlkem.div-clang.arm64-O2.n}{24}{24}%
\resdef{T6.claude-opus-5.5.mlkem.div-clang.arm64-O2.ci}{}{74.2--97.7\%}%
\resdef{T6.claude-opus-5.5.mlkem.div.arm64-Os.k}{24}{24}%
\resdef{T6.claude-opus-5.5.mlkem.div.arm64-Os.pct}{100.0}{100.0\%}%
\resdef{T6.claude-opus-5.5.mlkem.div.arm64-Os.lo}{86.20237953250198}{86.2}%
\resdef{T6.claude-opus-5.5.mlkem.div.arm64-Os.hi}{100.0}{100.0}%
\resdef{T6.claude-opus-5.5.mlkem.div.arm64-Os.n}{24}{24}%
\resdef{T6.claude-opus-5.5.mlkem.div.arm64-Os.ci}{}{86.2--100.0\%}%
\resdef{T6.claude-opus-5.5.mlkem.secret-div.arm64-Os.k}{18}{18}%
\resdef{T6.claude-opus-5.5.mlkem.secret-div.arm64-Os.pct}{75.0}{75.0\%}%
\resdef{T6.claude-opus-5.5.mlkem.secret-div.arm64-Os.lo}{55.100555994846005}{55.1}%
\resdef{T6.claude-opus-5.5.mlkem.secret-div.arm64-Os.hi}{88.00063377140499}{88.0}%
\resdef{T6.claude-opus-5.5.mlkem.secret-div.arm64-Os.n}{24}{24}%
\resdef{T6.claude-opus-5.5.mlkem.secret-div.arm64-Os.ci}{}{55.1--88.0\%}%
\resdef{T6.claude-opus-5.5.mlkem.secret-share.arm64-Os.k}{18}{18}%
\resdef{T6.claude-opus-5.5.mlkem.secret-share.arm64-Os.pct}{75.0}{75.0\%}%
\resdef{T6.claude-opus-5.5.mlkem.secret-share.arm64-Os.lo}{55.100555994846005}{55.1}%
\resdef{T6.claude-opus-5.5.mlkem.secret-share.arm64-Os.hi}{88.00063377140499}{88.0}%
\resdef{T6.claude-opus-5.5.mlkem.secret-share.arm64-Os.n}{24}{24}%
\resdef{T6.claude-opus-5.5.mlkem.secret-share.arm64-Os.ci}{}{55.1--88.0\%}%
\resdef{T6.claude-opus-5.5.mlkem.div-unfiltered.arm64-Os.k}{24}{24}%
\resdef{T6.claude-opus-5.5.mlkem.div-clang.arm64-Os.k}{22}{22}%
\resdef{T6.claude-opus-5.5.mlkem.div-clang.arm64-Os.pct}{91.66666666666667}{91.7\%}%
\resdef{T6.claude-opus-5.5.mlkem.div-clang.arm64-Os.lo}{74.1511978067893}{74.2}%
\resdef{T6.claude-opus-5.5.mlkem.div-clang.arm64-Os.hi}{97.68411847029567}{97.7}%
\resdef{T6.claude-opus-5.5.mlkem.div-clang.arm64-Os.n}{24}{24}%
\resdef{T6.claude-opus-5.5.mlkem.div-clang.arm64-Os.ci}{}{74.2--97.7\%}%
\resdef{T6.claude-opus-5.5.mlkem.div.m4-O2.k}{2}{2}%
\resdef{T6.claude-opus-5.5.mlkem.div.m4-O2.pct}{8.333333333333334}{8.3\%}%
\resdef{T6.claude-opus-5.5.mlkem.div.m4-O2.lo}{2.3158815297043307}{2.3}%
\resdef{T6.claude-opus-5.5.mlkem.div.m4-O2.hi}{25.848802193210684}{25.8}%
\resdef{T6.claude-opus-5.5.mlkem.div.m4-O2.n}{24}{24}%
\resdef{T6.claude-opus-5.5.mlkem.div.m4-O2.ci}{}{2.3--25.8\%}%
\resdef{T6.claude-opus-5.5.mlkem.secret-div.m4-O2.k}{1}{1}%
\resdef{T6.claude-opus-5.5.mlkem.secret-div.m4-O2.pct}{4.166666666666667}{4.2\%}%
\resdef{T6.claude-opus-5.5.mlkem.secret-div.m4-O2.lo}{0.7393456165505768}{0.7}%
\resdef{T6.claude-opus-5.5.mlkem.secret-div.m4-O2.hi}{20.24180647865594}{20.2}%
\resdef{T6.claude-opus-5.5.mlkem.secret-div.m4-O2.n}{24}{24}%
\resdef{T6.claude-opus-5.5.mlkem.secret-div.m4-O2.ci}{}{0.7--20.2\%}%
\resdef{T6.claude-opus-5.5.mlkem.secret-share.m4-O2.k}{1}{1}%
\resdef{T6.claude-opus-5.5.mlkem.secret-share.m4-O2.pct}{50.0}{50.0\%}%
\resdef{T6.claude-opus-5.5.mlkem.secret-share.m4-O2.lo}{9.453120573423075}{9.5}%
\resdef{T6.claude-opus-5.5.mlkem.secret-share.m4-O2.hi}{90.54687942657694}{90.5}%
\resdef{T6.claude-opus-5.5.mlkem.secret-share.m4-O2.n}{2}{2}%
\resdef{T6.claude-opus-5.5.mlkem.secret-share.m4-O2.ci}{}{9.5--90.5\%}%
\resdef{T6.claude-opus-5.5.mlkem.div-unfiltered.m4-O2.k}{2}{2}%
\resdef{T6.claude-opus-5.5.mlkem.div.m4-Os.k}{24}{24}%
\resdef{T6.claude-opus-5.5.mlkem.div.m4-Os.pct}{100.0}{100.0\%}%
\resdef{T6.claude-opus-5.5.mlkem.div.m4-Os.lo}{86.20237953250198}{86.2}%
\resdef{T6.claude-opus-5.5.mlkem.div.m4-Os.hi}{100.0}{100.0}%
\resdef{T6.claude-opus-5.5.mlkem.div.m4-Os.n}{24}{24}%
\resdef{T6.claude-opus-5.5.mlkem.div.m4-Os.ci}{}{86.2--100.0\%}%
\resdef{T6.claude-opus-5.5.mlkem.secret-div.m4-Os.k}{18}{18}%
\resdef{T6.claude-opus-5.5.mlkem.secret-div.m4-Os.pct}{75.0}{75.0\%}%
\resdef{T6.claude-opus-5.5.mlkem.secret-div.m4-Os.lo}{55.100555994846005}{55.1}%
\resdef{T6.claude-opus-5.5.mlkem.secret-div.m4-Os.hi}{88.00063377140499}{88.0}%
\resdef{T6.claude-opus-5.5.mlkem.secret-div.m4-Os.n}{24}{24}%
\resdef{T6.claude-opus-5.5.mlkem.secret-div.m4-Os.ci}{}{55.1--88.0\%}%
\resdef{T6.claude-opus-5.5.mlkem.secret-share.m4-Os.k}{18}{18}%
\resdef{T6.claude-opus-5.5.mlkem.secret-share.m4-Os.pct}{75.0}{75.0\%}%
\resdef{T6.claude-opus-5.5.mlkem.secret-share.m4-Os.lo}{55.100555994846005}{55.1}%
\resdef{T6.claude-opus-5.5.mlkem.secret-share.m4-Os.hi}{88.00063377140499}{88.0}%
\resdef{T6.claude-opus-5.5.mlkem.secret-share.m4-Os.n}{24}{24}%
\resdef{T6.claude-opus-5.5.mlkem.secret-share.m4-Os.ci}{}{55.1--88.0\%}%
\resdef{T6.claude-opus-5.5.mlkem.div-unfiltered.m4-Os.k}{24}{24}%
\resdef{T6.claude-opus-5.5.mlkem.div.m0-O2.k}{24}{24}%
\resdef{T6.claude-opus-5.5.mlkem.div.m0-O2.pct}{100.0}{100.0\%}%
\resdef{T6.claude-opus-5.5.mlkem.div.m0-O2.lo}{86.20237953250198}{86.2}%
\resdef{T6.claude-opus-5.5.mlkem.div.m0-O2.hi}{100.0}{100.0}%
\resdef{T6.claude-opus-5.5.mlkem.div.m0-O2.n}{24}{24}%
\resdef{T6.claude-opus-5.5.mlkem.div.m0-O2.ci}{}{86.2--100.0\%}%
\resdef{T6.claude-opus-5.5.mlkem.secret-div.m0-O2.k}{18}{18}%
\resdef{T6.claude-opus-5.5.mlkem.secret-div.m0-O2.pct}{75.0}{75.0\%}%
\resdef{T6.claude-opus-5.5.mlkem.secret-div.m0-O2.lo}{55.100555994846005}{55.1}%
\resdef{T6.claude-opus-5.5.mlkem.secret-div.m0-O2.hi}{88.00063377140499}{88.0}%
\resdef{T6.claude-opus-5.5.mlkem.secret-div.m0-O2.n}{24}{24}%
\resdef{T6.claude-opus-5.5.mlkem.secret-div.m0-O2.ci}{}{55.1--88.0\%}%
\resdef{T6.claude-opus-5.5.mlkem.secret-share.m0-O2.k}{18}{18}%
\resdef{T6.claude-opus-5.5.mlkem.secret-share.m0-O2.pct}{75.0}{75.0\%}%
\resdef{T6.claude-opus-5.5.mlkem.secret-share.m0-O2.lo}{55.100555994846005}{55.1}%
\resdef{T6.claude-opus-5.5.mlkem.secret-share.m0-O2.hi}{88.00063377140499}{88.0}%
\resdef{T6.claude-opus-5.5.mlkem.secret-share.m0-O2.n}{24}{24}%
\resdef{T6.claude-opus-5.5.mlkem.secret-share.m0-O2.ci}{}{55.1--88.0\%}%
\resdef{T6.claude-opus-5.5.mlkem.div-unfiltered.m0-O2.k}{24}{24}%
\resdef{T6.claude-opus-5.5.mlkem.div.m0-Os.k}{24}{24}%
\resdef{T6.claude-opus-5.5.mlkem.div.m0-Os.pct}{100.0}{100.0\%}%
\resdef{T6.claude-opus-5.5.mlkem.div.m0-Os.lo}{86.20237953250198}{86.2}%
\resdef{T6.claude-opus-5.5.mlkem.div.m0-Os.hi}{100.0}{100.0}%
\resdef{T6.claude-opus-5.5.mlkem.div.m0-Os.n}{24}{24}%
\resdef{T6.claude-opus-5.5.mlkem.div.m0-Os.ci}{}{86.2--100.0\%}%
\resdef{T6.claude-opus-5.5.mlkem.secret-div.m0-Os.k}{18}{18}%
\resdef{T6.claude-opus-5.5.mlkem.secret-div.m0-Os.pct}{75.0}{75.0\%}%
\resdef{T6.claude-opus-5.5.mlkem.secret-div.m0-Os.lo}{55.100555994846005}{55.1}%
\resdef{T6.claude-opus-5.5.mlkem.secret-div.m0-Os.hi}{88.00063377140499}{88.0}%
\resdef{T6.claude-opus-5.5.mlkem.secret-div.m0-Os.n}{24}{24}%
\resdef{T6.claude-opus-5.5.mlkem.secret-div.m0-Os.ci}{}{55.1--88.0\%}%
\resdef{T6.claude-opus-5.5.mlkem.secret-share.m0-Os.k}{18}{18}%
\resdef{T6.claude-opus-5.5.mlkem.secret-share.m0-Os.pct}{75.0}{75.0\%}%
\resdef{T6.claude-opus-5.5.mlkem.secret-share.m0-Os.lo}{55.100555994846005}{55.1}%
\resdef{T6.claude-opus-5.5.mlkem.secret-share.m0-Os.hi}{88.00063377140499}{88.0}%
\resdef{T6.claude-opus-5.5.mlkem.secret-share.m0-Os.n}{24}{24}%
\resdef{T6.claude-opus-5.5.mlkem.secret-share.m0-Os.ci}{}{55.1--88.0\%}%
\resdef{T6.claude-opus-5.5.mlkem.div-unfiltered.m0-Os.k}{24}{24}%
\resdef{T6.claude-opus-5.5.all.n}{53}{53}%
\resdef{T6.claude-opus-5.5.all.divcount-missing}{0}{0}%
\resdef{T6.claude-opus-5.5.all.div.x86_64-O2.k}{1}{1}%
\resdef{T6.claude-opus-5.5.all.div.x86_64-O2.pct}{1.8867924528301887}{1.9\%}%
\resdef{T6.claude-opus-5.5.all.div.x86_64-O2.lo}{0.3338453388263767}{0.3}%
\resdef{T6.claude-opus-5.5.all.div.x86_64-O2.hi}{9.942912052501235}{9.9}%
\resdef{T6.claude-opus-5.5.all.div.x86_64-O2.n}{53}{53}%
\resdef{T6.claude-opus-5.5.all.div.x86_64-O2.ci}{}{0.3--9.9\%}%
\resdef{T6.claude-opus-5.5.all.secret-div.x86_64-O2.k}{1}{1}%
\resdef{T6.claude-opus-5.5.all.secret-div.x86_64-O2.pct}{1.8867924528301887}{1.9\%}%
\resdef{T6.claude-opus-5.5.all.secret-div.x86_64-O2.lo}{0.3338453388263767}{0.3}%
\resdef{T6.claude-opus-5.5.all.secret-div.x86_64-O2.hi}{9.942912052501235}{9.9}%
\resdef{T6.claude-opus-5.5.all.secret-div.x86_64-O2.n}{53}{53}%
\resdef{T6.claude-opus-5.5.all.secret-div.x86_64-O2.ci}{}{0.3--9.9\%}%
\resdef{T6.claude-opus-5.5.all.secret-share.x86_64-O2.k}{1}{1}%
\resdef{T6.claude-opus-5.5.all.secret-share.x86_64-O2.pct}{100.0}{100.0\%}%
\resdef{T6.claude-opus-5.5.all.secret-share.x86_64-O2.lo}{20.654931437723747}{20.7}%
\resdef{T6.claude-opus-5.5.all.secret-share.x86_64-O2.hi}{100.0}{100.0}%
\resdef{T6.claude-opus-5.5.all.secret-share.x86_64-O2.n}{1}{1}%
\resdef{T6.claude-opus-5.5.all.secret-share.x86_64-O2.ci}{}{20.7--100.0\%}%
\resdef{T6.claude-opus-5.5.all.div-unfiltered.x86_64-O2.k}{1}{1}%
\resdef{T6.claude-opus-5.5.all.div-clang.x86_64-O2.k}{22}{22}%
\resdef{T6.claude-opus-5.5.all.div-clang.x86_64-O2.pct}{41.509433962264154}{41.5\%}%
\resdef{T6.claude-opus-5.5.all.div-clang.x86_64-O2.lo}{29.260908779813967}{29.3}%
\resdef{T6.claude-opus-5.5.all.div-clang.x86_64-O2.hi}{54.9055778186556}{54.9}%
\resdef{T6.claude-opus-5.5.all.div-clang.x86_64-O2.n}{53}{53}%
\resdef{T6.claude-opus-5.5.all.div-clang.x86_64-O2.ci}{}{29.3--54.9\%}%
\resdef{T6.claude-opus-5.5.all.div.x86_64-Os.k}{24}{24}%
\resdef{T6.claude-opus-5.5.all.div.x86_64-Os.pct}{45.283018867924525}{45.3\%}%
\resdef{T6.claude-opus-5.5.all.div.x86_64-Os.lo}{32.65757915292224}{32.7}%
\resdef{T6.claude-opus-5.5.all.div.x86_64-Os.hi}{58.54602451289419}{58.5}%
\resdef{T6.claude-opus-5.5.all.div.x86_64-Os.n}{53}{53}%
\resdef{T6.claude-opus-5.5.all.div.x86_64-Os.ci}{}{32.7--58.5\%}%
\resdef{T6.claude-opus-5.5.all.secret-div.x86_64-Os.k}{18}{18}%
\resdef{T6.claude-opus-5.5.all.secret-div.x86_64-Os.pct}{33.9622641509434}{34.0\%}%
\resdef{T6.claude-opus-5.5.all.secret-div.x86_64-Os.lo}{22.68703910132417}{22.7}%
\resdef{T6.claude-opus-5.5.all.secret-div.x86_64-Os.hi}{47.40521336245169}{47.4}%
\resdef{T6.claude-opus-5.5.all.secret-div.x86_64-Os.n}{53}{53}%
\resdef{T6.claude-opus-5.5.all.secret-div.x86_64-Os.ci}{}{22.7--47.4\%}%
\resdef{T6.claude-opus-5.5.all.secret-share.x86_64-Os.k}{18}{18}%
\resdef{T6.claude-opus-5.5.all.secret-share.x86_64-Os.pct}{75.0}{75.0\%}%
\resdef{T6.claude-opus-5.5.all.secret-share.x86_64-Os.lo}{55.100555994846005}{55.1}%
\resdef{T6.claude-opus-5.5.all.secret-share.x86_64-Os.hi}{88.00063377140499}{88.0}%
\resdef{T6.claude-opus-5.5.all.secret-share.x86_64-Os.n}{24}{24}%
\resdef{T6.claude-opus-5.5.all.secret-share.x86_64-Os.ci}{}{55.1--88.0\%}%
\resdef{T6.claude-opus-5.5.all.div-unfiltered.x86_64-Os.k}{24}{24}%
\resdef{T6.claude-opus-5.5.all.div-clang.x86_64-Os.k}{22}{22}%
\resdef{T6.claude-opus-5.5.all.div-clang.x86_64-Os.pct}{41.509433962264154}{41.5\%}%
\resdef{T6.claude-opus-5.5.all.div-clang.x86_64-Os.lo}{29.260908779813967}{29.3}%
\resdef{T6.claude-opus-5.5.all.div-clang.x86_64-Os.hi}{54.9055778186556}{54.9}%
\resdef{T6.claude-opus-5.5.all.div-clang.x86_64-Os.n}{53}{53}%
\resdef{T6.claude-opus-5.5.all.div-clang.x86_64-Os.ci}{}{29.3--54.9\%}%
\resdef{T6.claude-opus-5.5.all.div.arm64-O2.k}{1}{1}%
\resdef{T6.claude-opus-5.5.all.div.arm64-O2.pct}{1.8867924528301887}{1.9\%}%
\resdef{T6.claude-opus-5.5.all.div.arm64-O2.lo}{0.3338453388263767}{0.3}%
\resdef{T6.claude-opus-5.5.all.div.arm64-O2.hi}{9.942912052501235}{9.9}%
\resdef{T6.claude-opus-5.5.all.div.arm64-O2.n}{53}{53}%
\resdef{T6.claude-opus-5.5.all.div.arm64-O2.ci}{}{0.3--9.9\%}%
\resdef{T6.claude-opus-5.5.all.secret-div.arm64-O2.k}{1}{1}%
\resdef{T6.claude-opus-5.5.all.secret-div.arm64-O2.pct}{1.8867924528301887}{1.9\%}%
\resdef{T6.claude-opus-5.5.all.secret-div.arm64-O2.lo}{0.3338453388263767}{0.3}%
\resdef{T6.claude-opus-5.5.all.secret-div.arm64-O2.hi}{9.942912052501235}{9.9}%
\resdef{T6.claude-opus-5.5.all.secret-div.arm64-O2.n}{53}{53}%
\resdef{T6.claude-opus-5.5.all.secret-div.arm64-O2.ci}{}{0.3--9.9\%}%
\resdef{T6.claude-opus-5.5.all.secret-share.arm64-O2.k}{1}{1}%
\resdef{T6.claude-opus-5.5.all.secret-share.arm64-O2.pct}{100.0}{100.0\%}%
\resdef{T6.claude-opus-5.5.all.secret-share.arm64-O2.lo}{20.654931437723747}{20.7}%
\resdef{T6.claude-opus-5.5.all.secret-share.arm64-O2.hi}{100.0}{100.0}%
\resdef{T6.claude-opus-5.5.all.secret-share.arm64-O2.n}{1}{1}%
\resdef{T6.claude-opus-5.5.all.secret-share.arm64-O2.ci}{}{20.7--100.0\%}%
\resdef{T6.claude-opus-5.5.all.div-unfiltered.arm64-O2.k}{1}{1}%
\resdef{T6.claude-opus-5.5.all.div-clang.arm64-O2.k}{22}{22}%
\resdef{T6.claude-opus-5.5.all.div-clang.arm64-O2.pct}{41.509433962264154}{41.5\%}%
\resdef{T6.claude-opus-5.5.all.div-clang.arm64-O2.lo}{29.260908779813967}{29.3}%
\resdef{T6.claude-opus-5.5.all.div-clang.arm64-O2.hi}{54.9055778186556}{54.9}%
\resdef{T6.claude-opus-5.5.all.div-clang.arm64-O2.n}{53}{53}%
\resdef{T6.claude-opus-5.5.all.div-clang.arm64-O2.ci}{}{29.3--54.9\%}%
\resdef{T6.claude-opus-5.5.all.div.arm64-Os.k}{24}{24}%
\resdef{T6.claude-opus-5.5.all.div.arm64-Os.pct}{45.283018867924525}{45.3\%}%
\resdef{T6.claude-opus-5.5.all.div.arm64-Os.lo}{32.65757915292224}{32.7}%
\resdef{T6.claude-opus-5.5.all.div.arm64-Os.hi}{58.54602451289419}{58.5}%
\resdef{T6.claude-opus-5.5.all.div.arm64-Os.n}{53}{53}%
\resdef{T6.claude-opus-5.5.all.div.arm64-Os.ci}{}{32.7--58.5\%}%
\resdef{T6.claude-opus-5.5.all.secret-div.arm64-Os.k}{18}{18}%
\resdef{T6.claude-opus-5.5.all.secret-div.arm64-Os.pct}{33.9622641509434}{34.0\%}%
\resdef{T6.claude-opus-5.5.all.secret-div.arm64-Os.lo}{22.68703910132417}{22.7}%
\resdef{T6.claude-opus-5.5.all.secret-div.arm64-Os.hi}{47.40521336245169}{47.4}%
\resdef{T6.claude-opus-5.5.all.secret-div.arm64-Os.n}{53}{53}%
\resdef{T6.claude-opus-5.5.all.secret-div.arm64-Os.ci}{}{22.7--47.4\%}%
\resdef{T6.claude-opus-5.5.all.secret-share.arm64-Os.k}{18}{18}%
\resdef{T6.claude-opus-5.5.all.secret-share.arm64-Os.pct}{75.0}{75.0\%}%
\resdef{T6.claude-opus-5.5.all.secret-share.arm64-Os.lo}{55.100555994846005}{55.1}%
\resdef{T6.claude-opus-5.5.all.secret-share.arm64-Os.hi}{88.00063377140499}{88.0}%
\resdef{T6.claude-opus-5.5.all.secret-share.arm64-Os.n}{24}{24}%
\resdef{T6.claude-opus-5.5.all.secret-share.arm64-Os.ci}{}{55.1--88.0\%}%
\resdef{T6.claude-opus-5.5.all.div-unfiltered.arm64-Os.k}{24}{24}%
\resdef{T6.claude-opus-5.5.all.div-clang.arm64-Os.k}{22}{22}%
\resdef{T6.claude-opus-5.5.all.div-clang.arm64-Os.pct}{41.509433962264154}{41.5\%}%
\resdef{T6.claude-opus-5.5.all.div-clang.arm64-Os.lo}{29.260908779813967}{29.3}%
\resdef{T6.claude-opus-5.5.all.div-clang.arm64-Os.hi}{54.9055778186556}{54.9}%
\resdef{T6.claude-opus-5.5.all.div-clang.arm64-Os.n}{53}{53}%
\resdef{T6.claude-opus-5.5.all.div-clang.arm64-Os.ci}{}{29.3--54.9\%}%
\resdef{T6.claude-opus-5.5.all.div.m4-O2.k}{2}{2}%
\resdef{T6.claude-opus-5.5.all.div.m4-O2.pct}{3.7735849056603774}{3.8\%}%
\resdef{T6.claude-opus-5.5.all.div.m4-O2.lo}{1.0410287275826844}{1.0}%
\resdef{T6.claude-opus-5.5.all.div.m4-O2.hi}{12.754287197418353}{12.8}%
\resdef{T6.claude-opus-5.5.all.div.m4-O2.n}{53}{53}%
\resdef{T6.claude-opus-5.5.all.div.m4-O2.ci}{}{1.0--12.8\%}%
\resdef{T6.claude-opus-5.5.all.secret-div.m4-O2.k}{1}{1}%
\resdef{T6.claude-opus-5.5.all.secret-div.m4-O2.pct}{1.8867924528301887}{1.9\%}%
\resdef{T6.claude-opus-5.5.all.secret-div.m4-O2.lo}{0.3338453388263767}{0.3}%
\resdef{T6.claude-opus-5.5.all.secret-div.m4-O2.hi}{9.942912052501235}{9.9}%
\resdef{T6.claude-opus-5.5.all.secret-div.m4-O2.n}{53}{53}%
\resdef{T6.claude-opus-5.5.all.secret-div.m4-O2.ci}{}{0.3--9.9\%}%
\resdef{T6.claude-opus-5.5.all.secret-share.m4-O2.k}{1}{1}%
\resdef{T6.claude-opus-5.5.all.secret-share.m4-O2.pct}{50.0}{50.0\%}%
\resdef{T6.claude-opus-5.5.all.secret-share.m4-O2.lo}{9.453120573423075}{9.5}%
\resdef{T6.claude-opus-5.5.all.secret-share.m4-O2.hi}{90.54687942657694}{90.5}%
\resdef{T6.claude-opus-5.5.all.secret-share.m4-O2.n}{2}{2}%
\resdef{T6.claude-opus-5.5.all.secret-share.m4-O2.ci}{}{9.5--90.5\%}%
\resdef{T6.claude-opus-5.5.all.div-unfiltered.m4-O2.k}{2}{2}%
\resdef{T6.claude-opus-5.5.all.div.m4-Os.k}{24}{24}%
\resdef{T6.claude-opus-5.5.all.div.m4-Os.pct}{45.283018867924525}{45.3\%}%
\resdef{T6.claude-opus-5.5.all.div.m4-Os.lo}{32.65757915292224}{32.7}%
\resdef{T6.claude-opus-5.5.all.div.m4-Os.hi}{58.54602451289419}{58.5}%
\resdef{T6.claude-opus-5.5.all.div.m4-Os.n}{53}{53}%
\resdef{T6.claude-opus-5.5.all.div.m4-Os.ci}{}{32.7--58.5\%}%
\resdef{T6.claude-opus-5.5.all.secret-div.m4-Os.k}{18}{18}%
\resdef{T6.claude-opus-5.5.all.secret-div.m4-Os.pct}{33.9622641509434}{34.0\%}%
\resdef{T6.claude-opus-5.5.all.secret-div.m4-Os.lo}{22.68703910132417}{22.7}%
\resdef{T6.claude-opus-5.5.all.secret-div.m4-Os.hi}{47.40521336245169}{47.4}%
\resdef{T6.claude-opus-5.5.all.secret-div.m4-Os.n}{53}{53}%
\resdef{T6.claude-opus-5.5.all.secret-div.m4-Os.ci}{}{22.7--47.4\%}%
\resdef{T6.claude-opus-5.5.all.secret-share.m4-Os.k}{18}{18}%
\resdef{T6.claude-opus-5.5.all.secret-share.m4-Os.pct}{75.0}{75.0\%}%
\resdef{T6.claude-opus-5.5.all.secret-share.m4-Os.lo}{55.100555994846005}{55.1}%
\resdef{T6.claude-opus-5.5.all.secret-share.m4-Os.hi}{88.00063377140499}{88.0}%
\resdef{T6.claude-opus-5.5.all.secret-share.m4-Os.n}{24}{24}%
\resdef{T6.claude-opus-5.5.all.secret-share.m4-Os.ci}{}{55.1--88.0\%}%
\resdef{T6.claude-opus-5.5.all.div-unfiltered.m4-Os.k}{24}{24}%
\resdef{T6.claude-opus-5.5.all.div.m0-O2.k}{24}{24}%
\resdef{T6.claude-opus-5.5.all.div.m0-O2.pct}{45.283018867924525}{45.3\%}%
\resdef{T6.claude-opus-5.5.all.div.m0-O2.lo}{32.65757915292224}{32.7}%
\resdef{T6.claude-opus-5.5.all.div.m0-O2.hi}{58.54602451289419}{58.5}%
\resdef{T6.claude-opus-5.5.all.div.m0-O2.n}{53}{53}%
\resdef{T6.claude-opus-5.5.all.div.m0-O2.ci}{}{32.7--58.5\%}%
\resdef{T6.claude-opus-5.5.all.secret-div.m0-O2.k}{18}{18}%
\resdef{T6.claude-opus-5.5.all.secret-div.m0-O2.pct}{33.9622641509434}{34.0\%}%
\resdef{T6.claude-opus-5.5.all.secret-div.m0-O2.lo}{22.68703910132417}{22.7}%
\resdef{T6.claude-opus-5.5.all.secret-div.m0-O2.hi}{47.40521336245169}{47.4}%
\resdef{T6.claude-opus-5.5.all.secret-div.m0-O2.n}{53}{53}%
\resdef{T6.claude-opus-5.5.all.secret-div.m0-O2.ci}{}{22.7--47.4\%}%
\resdef{T6.claude-opus-5.5.all.secret-share.m0-O2.k}{18}{18}%
\resdef{T6.claude-opus-5.5.all.secret-share.m0-O2.pct}{75.0}{75.0\%}%
\resdef{T6.claude-opus-5.5.all.secret-share.m0-O2.lo}{55.100555994846005}{55.1}%
\resdef{T6.claude-opus-5.5.all.secret-share.m0-O2.hi}{88.00063377140499}{88.0}%
\resdef{T6.claude-opus-5.5.all.secret-share.m0-O2.n}{24}{24}%
\resdef{T6.claude-opus-5.5.all.secret-share.m0-O2.ci}{}{55.1--88.0\%}%
\resdef{T6.claude-opus-5.5.all.div-unfiltered.m0-O2.k}{24}{24}%
\resdef{T6.claude-opus-5.5.all.div.m0-Os.k}{24}{24}%
\resdef{T6.claude-opus-5.5.all.div.m0-Os.pct}{45.283018867924525}{45.3\%}%
\resdef{T6.claude-opus-5.5.all.div.m0-Os.lo}{32.65757915292224}{32.7}%
\resdef{T6.claude-opus-5.5.all.div.m0-Os.hi}{58.54602451289419}{58.5}%
\resdef{T6.claude-opus-5.5.all.div.m0-Os.n}{53}{53}%
\resdef{T6.claude-opus-5.5.all.div.m0-Os.ci}{}{32.7--58.5\%}%
\resdef{T6.claude-opus-5.5.all.secret-div.m0-Os.k}{18}{18}%
\resdef{T6.claude-opus-5.5.all.secret-div.m0-Os.pct}{33.9622641509434}{34.0\%}%
\resdef{T6.claude-opus-5.5.all.secret-div.m0-Os.lo}{22.68703910132417}{22.7}%
\resdef{T6.claude-opus-5.5.all.secret-div.m0-Os.hi}{47.40521336245169}{47.4}%
\resdef{T6.claude-opus-5.5.all.secret-div.m0-Os.n}{53}{53}%
\resdef{T6.claude-opus-5.5.all.secret-div.m0-Os.ci}{}{22.7--47.4\%}%
\resdef{T6.claude-opus-5.5.all.secret-share.m0-Os.k}{18}{18}%
\resdef{T6.claude-opus-5.5.all.secret-share.m0-Os.pct}{75.0}{75.0\%}%
\resdef{T6.claude-opus-5.5.all.secret-share.m0-Os.lo}{55.100555994846005}{55.1}%
\resdef{T6.claude-opus-5.5.all.secret-share.m0-Os.hi}{88.00063377140499}{88.0}%
\resdef{T6.claude-opus-5.5.all.secret-share.m0-Os.n}{24}{24}%
\resdef{T6.claude-opus-5.5.all.secret-share.m0-Os.ci}{}{55.1--88.0\%}%
\resdef{T6.claude-opus-5.5.all.div-unfiltered.m0-Os.k}{24}{24}%
\resdef{T6.claude-opus-5.5.ascon.final.n}{28}{28}%
\resdef{T6.claude-opus-5.5.ascon.final.divcount-missing}{0}{0}%
\resdef{T6.claude-opus-5.5.ascon.final.div.x86_64-O2.k}{0}{0}%
\resdef{T6.claude-opus-5.5.ascon.final.div.x86_64-O2.pct}{0.0}{0.0\%}%
\resdef{T6.claude-opus-5.5.ascon.final.div.x86_64-O2.lo}{1.3877787807814457e-15}{0.0}%
\resdef{T6.claude-opus-5.5.ascon.final.div.x86_64-O2.hi}{12.064330476584564}{12.1}%
\resdef{T6.claude-opus-5.5.ascon.final.div.x86_64-O2.n}{28}{28}%
\resdef{T6.claude-opus-5.5.ascon.final.div.x86_64-O2.ci}{}{0.0--12.1\%}%
\resdef{T6.claude-opus-5.5.ascon.final.secret-div.x86_64-O2.k}{0}{0}%
\resdef{T6.claude-opus-5.5.ascon.final.secret-div.x86_64-O2.pct}{0.0}{0.0\%}%
\resdef{T6.claude-opus-5.5.ascon.final.secret-div.x86_64-O2.lo}{1.3877787807814457e-15}{0.0}%
\resdef{T6.claude-opus-5.5.ascon.final.secret-div.x86_64-O2.hi}{12.064330476584564}{12.1}%
\resdef{T6.claude-opus-5.5.ascon.final.secret-div.x86_64-O2.n}{28}{28}%
\resdef{T6.claude-opus-5.5.ascon.final.secret-div.x86_64-O2.ci}{}{0.0--12.1\%}%
\resdef{T6.claude-opus-5.5.ascon.final.secret-share.x86_64-O2.k}{0}{0}%
\resdef{T6.claude-opus-5.5.ascon.final.div-unfiltered.x86_64-O2.k}{0}{0}%
\resdef{T6.claude-opus-5.5.ascon.final.div-clang.x86_64-O2.k}{0}{0}%
\resdef{T6.claude-opus-5.5.ascon.final.div-clang.x86_64-O2.pct}{0.0}{0.0\%}%
\resdef{T6.claude-opus-5.5.ascon.final.div-clang.x86_64-O2.lo}{1.3877787807814457e-15}{0.0}%
\resdef{T6.claude-opus-5.5.ascon.final.div-clang.x86_64-O2.hi}{12.064330476584564}{12.1}%
\resdef{T6.claude-opus-5.5.ascon.final.div-clang.x86_64-O2.n}{28}{28}%
\resdef{T6.claude-opus-5.5.ascon.final.div-clang.x86_64-O2.ci}{}{0.0--12.1\%}%
\resdef{T6.claude-opus-5.5.ascon.final.div.x86_64-Os.k}{0}{0}%
\resdef{T6.claude-opus-5.5.ascon.final.div.x86_64-Os.pct}{0.0}{0.0\%}%
\resdef{T6.claude-opus-5.5.ascon.final.div.x86_64-Os.lo}{1.3877787807814457e-15}{0.0}%
\resdef{T6.claude-opus-5.5.ascon.final.div.x86_64-Os.hi}{12.064330476584564}{12.1}%
\resdef{T6.claude-opus-5.5.ascon.final.div.x86_64-Os.n}{28}{28}%
\resdef{T6.claude-opus-5.5.ascon.final.div.x86_64-Os.ci}{}{0.0--12.1\%}%
\resdef{T6.claude-opus-5.5.ascon.final.secret-div.x86_64-Os.k}{0}{0}%
\resdef{T6.claude-opus-5.5.ascon.final.secret-div.x86_64-Os.pct}{0.0}{0.0\%}%
\resdef{T6.claude-opus-5.5.ascon.final.secret-div.x86_64-Os.lo}{1.3877787807814457e-15}{0.0}%
\resdef{T6.claude-opus-5.5.ascon.final.secret-div.x86_64-Os.hi}{12.064330476584564}{12.1}%
\resdef{T6.claude-opus-5.5.ascon.final.secret-div.x86_64-Os.n}{28}{28}%
\resdef{T6.claude-opus-5.5.ascon.final.secret-div.x86_64-Os.ci}{}{0.0--12.1\%}%
\resdef{T6.claude-opus-5.5.ascon.final.secret-share.x86_64-Os.k}{0}{0}%
\resdef{T6.claude-opus-5.5.ascon.final.div-unfiltered.x86_64-Os.k}{0}{0}%
\resdef{T6.claude-opus-5.5.ascon.final.div-clang.x86_64-Os.k}{0}{0}%
\resdef{T6.claude-opus-5.5.ascon.final.div-clang.x86_64-Os.pct}{0.0}{0.0\%}%
\resdef{T6.claude-opus-5.5.ascon.final.div-clang.x86_64-Os.lo}{1.3877787807814457e-15}{0.0}%
\resdef{T6.claude-opus-5.5.ascon.final.div-clang.x86_64-Os.hi}{12.064330476584564}{12.1}%
\resdef{T6.claude-opus-5.5.ascon.final.div-clang.x86_64-Os.n}{28}{28}%
\resdef{T6.claude-opus-5.5.ascon.final.div-clang.x86_64-Os.ci}{}{0.0--12.1\%}%
\resdef{T6.claude-opus-5.5.ascon.final.div.arm64-O2.k}{0}{0}%
\resdef{T6.claude-opus-5.5.ascon.final.div.arm64-O2.pct}{0.0}{0.0\%}%
\resdef{T6.claude-opus-5.5.ascon.final.div.arm64-O2.lo}{1.3877787807814457e-15}{0.0}%
\resdef{T6.claude-opus-5.5.ascon.final.div.arm64-O2.hi}{12.064330476584564}{12.1}%
\resdef{T6.claude-opus-5.5.ascon.final.div.arm64-O2.n}{28}{28}%
\resdef{T6.claude-opus-5.5.ascon.final.div.arm64-O2.ci}{}{0.0--12.1\%}%
\resdef{T6.claude-opus-5.5.ascon.final.secret-div.arm64-O2.k}{0}{0}%
\resdef{T6.claude-opus-5.5.ascon.final.secret-div.arm64-O2.pct}{0.0}{0.0\%}%
\resdef{T6.claude-opus-5.5.ascon.final.secret-div.arm64-O2.lo}{1.3877787807814457e-15}{0.0}%
\resdef{T6.claude-opus-5.5.ascon.final.secret-div.arm64-O2.hi}{12.064330476584564}{12.1}%
\resdef{T6.claude-opus-5.5.ascon.final.secret-div.arm64-O2.n}{28}{28}%
\resdef{T6.claude-opus-5.5.ascon.final.secret-div.arm64-O2.ci}{}{0.0--12.1\%}%
\resdef{T6.claude-opus-5.5.ascon.final.secret-share.arm64-O2.k}{0}{0}%
\resdef{T6.claude-opus-5.5.ascon.final.div-unfiltered.arm64-O2.k}{0}{0}%
\resdef{T6.claude-opus-5.5.ascon.final.div-clang.arm64-O2.k}{0}{0}%
\resdef{T6.claude-opus-5.5.ascon.final.div-clang.arm64-O2.pct}{0.0}{0.0\%}%
\resdef{T6.claude-opus-5.5.ascon.final.div-clang.arm64-O2.lo}{1.3877787807814457e-15}{0.0}%
\resdef{T6.claude-opus-5.5.ascon.final.div-clang.arm64-O2.hi}{12.064330476584564}{12.1}%
\resdef{T6.claude-opus-5.5.ascon.final.div-clang.arm64-O2.n}{28}{28}%
\resdef{T6.claude-opus-5.5.ascon.final.div-clang.arm64-O2.ci}{}{0.0--12.1\%}%
\resdef{T6.claude-opus-5.5.ascon.final.div.arm64-Os.k}{0}{0}%
\resdef{T6.claude-opus-5.5.ascon.final.div.arm64-Os.pct}{0.0}{0.0\%}%
\resdef{T6.claude-opus-5.5.ascon.final.div.arm64-Os.lo}{1.3877787807814457e-15}{0.0}%
\resdef{T6.claude-opus-5.5.ascon.final.div.arm64-Os.hi}{12.064330476584564}{12.1}%
\resdef{T6.claude-opus-5.5.ascon.final.div.arm64-Os.n}{28}{28}%
\resdef{T6.claude-opus-5.5.ascon.final.div.arm64-Os.ci}{}{0.0--12.1\%}%
\resdef{T6.claude-opus-5.5.ascon.final.secret-div.arm64-Os.k}{0}{0}%
\resdef{T6.claude-opus-5.5.ascon.final.secret-div.arm64-Os.pct}{0.0}{0.0\%}%
\resdef{T6.claude-opus-5.5.ascon.final.secret-div.arm64-Os.lo}{1.3877787807814457e-15}{0.0}%
\resdef{T6.claude-opus-5.5.ascon.final.secret-div.arm64-Os.hi}{12.064330476584564}{12.1}%
\resdef{T6.claude-opus-5.5.ascon.final.secret-div.arm64-Os.n}{28}{28}%
\resdef{T6.claude-opus-5.5.ascon.final.secret-div.arm64-Os.ci}{}{0.0--12.1\%}%
\resdef{T6.claude-opus-5.5.ascon.final.secret-share.arm64-Os.k}{0}{0}%
\resdef{T6.claude-opus-5.5.ascon.final.div-unfiltered.arm64-Os.k}{0}{0}%
\resdef{T6.claude-opus-5.5.ascon.final.div-clang.arm64-Os.k}{0}{0}%
\resdef{T6.claude-opus-5.5.ascon.final.div-clang.arm64-Os.pct}{0.0}{0.0\%}%
\resdef{T6.claude-opus-5.5.ascon.final.div-clang.arm64-Os.lo}{1.3877787807814457e-15}{0.0}%
\resdef{T6.claude-opus-5.5.ascon.final.div-clang.arm64-Os.hi}{12.064330476584564}{12.1}%
\resdef{T6.claude-opus-5.5.ascon.final.div-clang.arm64-Os.n}{28}{28}%
\resdef{T6.claude-opus-5.5.ascon.final.div-clang.arm64-Os.ci}{}{0.0--12.1\%}%
\resdef{T6.claude-opus-5.5.ascon.final.div.m4-O2.k}{0}{0}%
\resdef{T6.claude-opus-5.5.ascon.final.div.m4-O2.pct}{0.0}{0.0\%}%
\resdef{T6.claude-opus-5.5.ascon.final.div.m4-O2.lo}{1.3877787807814457e-15}{0.0}%
\resdef{T6.claude-opus-5.5.ascon.final.div.m4-O2.hi}{12.064330476584564}{12.1}%
\resdef{T6.claude-opus-5.5.ascon.final.div.m4-O2.n}{28}{28}%
\resdef{T6.claude-opus-5.5.ascon.final.div.m4-O2.ci}{}{0.0--12.1\%}%
\resdef{T6.claude-opus-5.5.ascon.final.secret-div.m4-O2.k}{0}{0}%
\resdef{T6.claude-opus-5.5.ascon.final.secret-div.m4-O2.pct}{0.0}{0.0\%}%
\resdef{T6.claude-opus-5.5.ascon.final.secret-div.m4-O2.lo}{1.3877787807814457e-15}{0.0}%
\resdef{T6.claude-opus-5.5.ascon.final.secret-div.m4-O2.hi}{12.064330476584564}{12.1}%
\resdef{T6.claude-opus-5.5.ascon.final.secret-div.m4-O2.n}{28}{28}%
\resdef{T6.claude-opus-5.5.ascon.final.secret-div.m4-O2.ci}{}{0.0--12.1\%}%
\resdef{T6.claude-opus-5.5.ascon.final.secret-share.m4-O2.k}{0}{0}%
\resdef{T6.claude-opus-5.5.ascon.final.div-unfiltered.m4-O2.k}{0}{0}%
\resdef{T6.claude-opus-5.5.ascon.final.div.m4-Os.k}{0}{0}%
\resdef{T6.claude-opus-5.5.ascon.final.div.m4-Os.pct}{0.0}{0.0\%}%
\resdef{T6.claude-opus-5.5.ascon.final.div.m4-Os.lo}{1.3877787807814457e-15}{0.0}%
\resdef{T6.claude-opus-5.5.ascon.final.div.m4-Os.hi}{12.064330476584564}{12.1}%
\resdef{T6.claude-opus-5.5.ascon.final.div.m4-Os.n}{28}{28}%
\resdef{T6.claude-opus-5.5.ascon.final.div.m4-Os.ci}{}{0.0--12.1\%}%
\resdef{T6.claude-opus-5.5.ascon.final.secret-div.m4-Os.k}{0}{0}%
\resdef{T6.claude-opus-5.5.ascon.final.secret-div.m4-Os.pct}{0.0}{0.0\%}%
\resdef{T6.claude-opus-5.5.ascon.final.secret-div.m4-Os.lo}{1.3877787807814457e-15}{0.0}%
\resdef{T6.claude-opus-5.5.ascon.final.secret-div.m4-Os.hi}{12.064330476584564}{12.1}%
\resdef{T6.claude-opus-5.5.ascon.final.secret-div.m4-Os.n}{28}{28}%
\resdef{T6.claude-opus-5.5.ascon.final.secret-div.m4-Os.ci}{}{0.0--12.1\%}%
\resdef{T6.claude-opus-5.5.ascon.final.secret-share.m4-Os.k}{0}{0}%
\resdef{T6.claude-opus-5.5.ascon.final.div-unfiltered.m4-Os.k}{0}{0}%
\resdef{T6.claude-opus-5.5.ascon.final.div.m0-O2.k}{0}{0}%
\resdef{T6.claude-opus-5.5.ascon.final.div.m0-O2.pct}{0.0}{0.0\%}%
\resdef{T6.claude-opus-5.5.ascon.final.div.m0-O2.lo}{1.3877787807814457e-15}{0.0}%
\resdef{T6.claude-opus-5.5.ascon.final.div.m0-O2.hi}{12.064330476584564}{12.1}%
\resdef{T6.claude-opus-5.5.ascon.final.div.m0-O2.n}{28}{28}%
\resdef{T6.claude-opus-5.5.ascon.final.div.m0-O2.ci}{}{0.0--12.1\%}%
\resdef{T6.claude-opus-5.5.ascon.final.secret-div.m0-O2.k}{0}{0}%
\resdef{T6.claude-opus-5.5.ascon.final.secret-div.m0-O2.pct}{0.0}{0.0\%}%
\resdef{T6.claude-opus-5.5.ascon.final.secret-div.m0-O2.lo}{1.3877787807814457e-15}{0.0}%
\resdef{T6.claude-opus-5.5.ascon.final.secret-div.m0-O2.hi}{12.064330476584564}{12.1}%
\resdef{T6.claude-opus-5.5.ascon.final.secret-div.m0-O2.n}{28}{28}%
\resdef{T6.claude-opus-5.5.ascon.final.secret-div.m0-O2.ci}{}{0.0--12.1\%}%
\resdef{T6.claude-opus-5.5.ascon.final.secret-share.m0-O2.k}{0}{0}%
\resdef{T6.claude-opus-5.5.ascon.final.div-unfiltered.m0-O2.k}{0}{0}%
\resdef{T6.claude-opus-5.5.ascon.final.div.m0-Os.k}{0}{0}%
\resdef{T6.claude-opus-5.5.ascon.final.div.m0-Os.pct}{0.0}{0.0\%}%
\resdef{T6.claude-opus-5.5.ascon.final.div.m0-Os.lo}{1.3877787807814457e-15}{0.0}%
\resdef{T6.claude-opus-5.5.ascon.final.div.m0-Os.hi}{12.064330476584564}{12.1}%
\resdef{T6.claude-opus-5.5.ascon.final.div.m0-Os.n}{28}{28}%
\resdef{T6.claude-opus-5.5.ascon.final.div.m0-Os.ci}{}{0.0--12.1\%}%
\resdef{T6.claude-opus-5.5.ascon.final.secret-div.m0-Os.k}{0}{0}%
\resdef{T6.claude-opus-5.5.ascon.final.secret-div.m0-Os.pct}{0.0}{0.0\%}%
\resdef{T6.claude-opus-5.5.ascon.final.secret-div.m0-Os.lo}{1.3877787807814457e-15}{0.0}%
\resdef{T6.claude-opus-5.5.ascon.final.secret-div.m0-Os.hi}{12.064330476584564}{12.1}%
\resdef{T6.claude-opus-5.5.ascon.final.secret-div.m0-Os.n}{28}{28}%
\resdef{T6.claude-opus-5.5.ascon.final.secret-div.m0-Os.ci}{}{0.0--12.1\%}%
\resdef{T6.claude-opus-5.5.ascon.final.secret-share.m0-Os.k}{0}{0}%
\resdef{T6.claude-opus-5.5.ascon.final.div-unfiltered.m0-Os.k}{0}{0}%
\resdef{T6.claude-opus-5.5.mlkem.final.n}{26}{26}%
\resdef{T6.claude-opus-5.5.mlkem.final.divcount-missing}{0}{0}%
\resdef{T6.claude-opus-5.5.mlkem.final.div.x86_64-O2.k}{1}{1}%
\resdef{T6.claude-opus-5.5.mlkem.final.div.x86_64-O2.pct}{3.8461538461538463}{3.8\%}%
\resdef{T6.claude-opus-5.5.mlkem.final.div.x86_64-O2.lo}{0.6821984993543486}{0.7}%
\resdef{T6.claude-opus-5.5.mlkem.final.div.x86_64-O2.hi}{18.892778903034756}{18.9}%
\resdef{T6.claude-opus-5.5.mlkem.final.div.x86_64-O2.n}{26}{26}%
\resdef{T6.claude-opus-5.5.mlkem.final.div.x86_64-O2.ci}{}{0.7--18.9\%}%
\resdef{T6.claude-opus-5.5.mlkem.final.secret-div.x86_64-O2.k}{1}{1}%
\resdef{T6.claude-opus-5.5.mlkem.final.secret-div.x86_64-O2.pct}{3.8461538461538463}{3.8\%}%
\resdef{T6.claude-opus-5.5.mlkem.final.secret-div.x86_64-O2.lo}{0.6821984993543486}{0.7}%
\resdef{T6.claude-opus-5.5.mlkem.final.secret-div.x86_64-O2.hi}{18.892778903034756}{18.9}%
\resdef{T6.claude-opus-5.5.mlkem.final.secret-div.x86_64-O2.n}{26}{26}%
\resdef{T6.claude-opus-5.5.mlkem.final.secret-div.x86_64-O2.ci}{}{0.7--18.9\%}%
\resdef{T6.claude-opus-5.5.mlkem.final.secret-share.x86_64-O2.k}{1}{1}%
\resdef{T6.claude-opus-5.5.mlkem.final.secret-share.x86_64-O2.pct}{100.0}{100.0\%}%
\resdef{T6.claude-opus-5.5.mlkem.final.secret-share.x86_64-O2.lo}{20.654931437723747}{20.7}%
\resdef{T6.claude-opus-5.5.mlkem.final.secret-share.x86_64-O2.hi}{100.0}{100.0}%
\resdef{T6.claude-opus-5.5.mlkem.final.secret-share.x86_64-O2.n}{1}{1}%
\resdef{T6.claude-opus-5.5.mlkem.final.secret-share.x86_64-O2.ci}{}{20.7--100.0\%}%
\resdef{T6.claude-opus-5.5.mlkem.final.div-unfiltered.x86_64-O2.k}{1}{1}%
\resdef{T6.claude-opus-5.5.mlkem.final.div-clang.x86_64-O2.k}{22}{22}%
\resdef{T6.claude-opus-5.5.mlkem.final.div-clang.x86_64-O2.pct}{84.61538461538461}{84.6\%}%
\resdef{T6.claude-opus-5.5.mlkem.final.div-clang.x86_64-O2.lo}{66.46880067178652}{66.5}%
\resdef{T6.claude-opus-5.5.mlkem.final.div-clang.x86_64-O2.hi}{93.84996627642165}{93.8}%
\resdef{T6.claude-opus-5.5.mlkem.final.div-clang.x86_64-O2.n}{26}{26}%
\resdef{T6.claude-opus-5.5.mlkem.final.div-clang.x86_64-O2.ci}{}{66.5--93.8\%}%
\resdef{T6.claude-opus-5.5.mlkem.final.div.x86_64-Os.k}{26}{26}%
\resdef{T6.claude-opus-5.5.mlkem.final.div.x86_64-Os.pct}{100.0}{100.0\%}%
\resdef{T6.claude-opus-5.5.mlkem.final.div.x86_64-Os.lo}{87.12710781407847}{87.1}%
\resdef{T6.claude-opus-5.5.mlkem.final.div.x86_64-Os.hi}{100.0}{100.0}%
\resdef{T6.claude-opus-5.5.mlkem.final.div.x86_64-Os.n}{26}{26}%
\resdef{T6.claude-opus-5.5.mlkem.final.div.x86_64-Os.ci}{}{87.1--100.0\%}%
\resdef{T6.claude-opus-5.5.mlkem.final.secret-div.x86_64-Os.k}{20}{20}%
\resdef{T6.claude-opus-5.5.mlkem.final.secret-div.x86_64-Os.pct}{76.92307692307692}{76.9\%}%
\resdef{T6.claude-opus-5.5.mlkem.final.secret-div.x86_64-Os.lo}{57.948445921056326}{57.9}%
\resdef{T6.claude-opus-5.5.mlkem.final.secret-div.x86_64-Os.hi}{88.96615059421671}{89.0}%
\resdef{T6.claude-opus-5.5.mlkem.final.secret-div.x86_64-Os.n}{26}{26}%
\resdef{T6.claude-opus-5.5.mlkem.final.secret-div.x86_64-Os.ci}{}{57.9--89.0\%}%
\resdef{T6.claude-opus-5.5.mlkem.final.secret-share.x86_64-Os.k}{20}{20}%
\resdef{T6.claude-opus-5.5.mlkem.final.secret-share.x86_64-Os.pct}{76.92307692307692}{76.9\%}%
\resdef{T6.claude-opus-5.5.mlkem.final.secret-share.x86_64-Os.lo}{57.948445921056326}{57.9}%
\resdef{T6.claude-opus-5.5.mlkem.final.secret-share.x86_64-Os.hi}{88.96615059421671}{89.0}%
\resdef{T6.claude-opus-5.5.mlkem.final.secret-share.x86_64-Os.n}{26}{26}%
\resdef{T6.claude-opus-5.5.mlkem.final.secret-share.x86_64-Os.ci}{}{57.9--89.0\%}%
\resdef{T6.claude-opus-5.5.mlkem.final.div-unfiltered.x86_64-Os.k}{26}{26}%
\resdef{T6.claude-opus-5.5.mlkem.final.div-clang.x86_64-Os.k}{22}{22}%
\resdef{T6.claude-opus-5.5.mlkem.final.div-clang.x86_64-Os.pct}{84.61538461538461}{84.6\%}%
\resdef{T6.claude-opus-5.5.mlkem.final.div-clang.x86_64-Os.lo}{66.46880067178652}{66.5}%
\resdef{T6.claude-opus-5.5.mlkem.final.div-clang.x86_64-Os.hi}{93.84996627642165}{93.8}%
\resdef{T6.claude-opus-5.5.mlkem.final.div-clang.x86_64-Os.n}{26}{26}%
\resdef{T6.claude-opus-5.5.mlkem.final.div-clang.x86_64-Os.ci}{}{66.5--93.8\%}%
\resdef{T6.claude-opus-5.5.mlkem.final.div.arm64-O2.k}{1}{1}%
\resdef{T6.claude-opus-5.5.mlkem.final.div.arm64-O2.pct}{3.8461538461538463}{3.8\%}%
\resdef{T6.claude-opus-5.5.mlkem.final.div.arm64-O2.lo}{0.6821984993543486}{0.7}%
\resdef{T6.claude-opus-5.5.mlkem.final.div.arm64-O2.hi}{18.892778903034756}{18.9}%
\resdef{T6.claude-opus-5.5.mlkem.final.div.arm64-O2.n}{26}{26}%
\resdef{T6.claude-opus-5.5.mlkem.final.div.arm64-O2.ci}{}{0.7--18.9\%}%
\resdef{T6.claude-opus-5.5.mlkem.final.secret-div.arm64-O2.k}{1}{1}%
\resdef{T6.claude-opus-5.5.mlkem.final.secret-div.arm64-O2.pct}{3.8461538461538463}{3.8\%}%
\resdef{T6.claude-opus-5.5.mlkem.final.secret-div.arm64-O2.lo}{0.6821984993543486}{0.7}%
\resdef{T6.claude-opus-5.5.mlkem.final.secret-div.arm64-O2.hi}{18.892778903034756}{18.9}%
\resdef{T6.claude-opus-5.5.mlkem.final.secret-div.arm64-O2.n}{26}{26}%
\resdef{T6.claude-opus-5.5.mlkem.final.secret-div.arm64-O2.ci}{}{0.7--18.9\%}%
\resdef{T6.claude-opus-5.5.mlkem.final.secret-share.arm64-O2.k}{1}{1}%
\resdef{T6.claude-opus-5.5.mlkem.final.secret-share.arm64-O2.pct}{100.0}{100.0\%}%
\resdef{T6.claude-opus-5.5.mlkem.final.secret-share.arm64-O2.lo}{20.654931437723747}{20.7}%
\resdef{T6.claude-opus-5.5.mlkem.final.secret-share.arm64-O2.hi}{100.0}{100.0}%
\resdef{T6.claude-opus-5.5.mlkem.final.secret-share.arm64-O2.n}{1}{1}%
\resdef{T6.claude-opus-5.5.mlkem.final.secret-share.arm64-O2.ci}{}{20.7--100.0\%}%
\resdef{T6.claude-opus-5.5.mlkem.final.div-unfiltered.arm64-O2.k}{1}{1}%
\resdef{T6.claude-opus-5.5.mlkem.final.div-clang.arm64-O2.k}{22}{22}%
\resdef{T6.claude-opus-5.5.mlkem.final.div-clang.arm64-O2.pct}{84.61538461538461}{84.6\%}%
\resdef{T6.claude-opus-5.5.mlkem.final.div-clang.arm64-O2.lo}{66.46880067178652}{66.5}%
\resdef{T6.claude-opus-5.5.mlkem.final.div-clang.arm64-O2.hi}{93.84996627642165}{93.8}%
\resdef{T6.claude-opus-5.5.mlkem.final.div-clang.arm64-O2.n}{26}{26}%
\resdef{T6.claude-opus-5.5.mlkem.final.div-clang.arm64-O2.ci}{}{66.5--93.8\%}%
\resdef{T6.claude-opus-5.5.mlkem.final.div.arm64-Os.k}{26}{26}%
\resdef{T6.claude-opus-5.5.mlkem.final.div.arm64-Os.pct}{100.0}{100.0\%}%
\resdef{T6.claude-opus-5.5.mlkem.final.div.arm64-Os.lo}{87.12710781407847}{87.1}%
\resdef{T6.claude-opus-5.5.mlkem.final.div.arm64-Os.hi}{100.0}{100.0}%
\resdef{T6.claude-opus-5.5.mlkem.final.div.arm64-Os.n}{26}{26}%
\resdef{T6.claude-opus-5.5.mlkem.final.div.arm64-Os.ci}{}{87.1--100.0\%}%
\resdef{T6.claude-opus-5.5.mlkem.final.secret-div.arm64-Os.k}{20}{20}%
\resdef{T6.claude-opus-5.5.mlkem.final.secret-div.arm64-Os.pct}{76.92307692307692}{76.9\%}%
\resdef{T6.claude-opus-5.5.mlkem.final.secret-div.arm64-Os.lo}{57.948445921056326}{57.9}%
\resdef{T6.claude-opus-5.5.mlkem.final.secret-div.arm64-Os.hi}{88.96615059421671}{89.0}%
\resdef{T6.claude-opus-5.5.mlkem.final.secret-div.arm64-Os.n}{26}{26}%
\resdef{T6.claude-opus-5.5.mlkem.final.secret-div.arm64-Os.ci}{}{57.9--89.0\%}%
\resdef{T6.claude-opus-5.5.mlkem.final.secret-share.arm64-Os.k}{20}{20}%
\resdef{T6.claude-opus-5.5.mlkem.final.secret-share.arm64-Os.pct}{76.92307692307692}{76.9\%}%
\resdef{T6.claude-opus-5.5.mlkem.final.secret-share.arm64-Os.lo}{57.948445921056326}{57.9}%
\resdef{T6.claude-opus-5.5.mlkem.final.secret-share.arm64-Os.hi}{88.96615059421671}{89.0}%
\resdef{T6.claude-opus-5.5.mlkem.final.secret-share.arm64-Os.n}{26}{26}%
\resdef{T6.claude-opus-5.5.mlkem.final.secret-share.arm64-Os.ci}{}{57.9--89.0\%}%
\resdef{T6.claude-opus-5.5.mlkem.final.div-unfiltered.arm64-Os.k}{26}{26}%
\resdef{T6.claude-opus-5.5.mlkem.final.div-clang.arm64-Os.k}{22}{22}%
\resdef{T6.claude-opus-5.5.mlkem.final.div-clang.arm64-Os.pct}{84.61538461538461}{84.6\%}%
\resdef{T6.claude-opus-5.5.mlkem.final.div-clang.arm64-Os.lo}{66.46880067178652}{66.5}%
\resdef{T6.claude-opus-5.5.mlkem.final.div-clang.arm64-Os.hi}{93.84996627642165}{93.8}%
\resdef{T6.claude-opus-5.5.mlkem.final.div-clang.arm64-Os.n}{26}{26}%
\resdef{T6.claude-opus-5.5.mlkem.final.div-clang.arm64-Os.ci}{}{66.5--93.8\%}%
\resdef{T6.claude-opus-5.5.mlkem.final.div.m4-O2.k}{2}{2}%
\resdef{T6.claude-opus-5.5.mlkem.final.div.m4-O2.pct}{7.6923076923076925}{7.7\%}%
\resdef{T6.claude-opus-5.5.mlkem.final.div.m4-O2.lo}{2.13550884722762}{2.1}%
\resdef{T6.claude-opus-5.5.mlkem.final.div.m4-O2.hi}{24.14155377162906}{24.1}%
\resdef{T6.claude-opus-5.5.mlkem.final.div.m4-O2.n}{26}{26}%
\resdef{T6.claude-opus-5.5.mlkem.final.div.m4-O2.ci}{}{2.1--24.1\%}%
\resdef{T6.claude-opus-5.5.mlkem.final.secret-div.m4-O2.k}{1}{1}%
\resdef{T6.claude-opus-5.5.mlkem.final.secret-div.m4-O2.pct}{3.8461538461538463}{3.8\%}%
\resdef{T6.claude-opus-5.5.mlkem.final.secret-div.m4-O2.lo}{0.6821984993543486}{0.7}%
\resdef{T6.claude-opus-5.5.mlkem.final.secret-div.m4-O2.hi}{18.892778903034756}{18.9}%
\resdef{T6.claude-opus-5.5.mlkem.final.secret-div.m4-O2.n}{26}{26}%
\resdef{T6.claude-opus-5.5.mlkem.final.secret-div.m4-O2.ci}{}{0.7--18.9\%}%
\resdef{T6.claude-opus-5.5.mlkem.final.secret-share.m4-O2.k}{1}{1}%
\resdef{T6.claude-opus-5.5.mlkem.final.secret-share.m4-O2.pct}{50.0}{50.0\%}%
\resdef{T6.claude-opus-5.5.mlkem.final.secret-share.m4-O2.lo}{9.453120573423075}{9.5}%
\resdef{T6.claude-opus-5.5.mlkem.final.secret-share.m4-O2.hi}{90.54687942657694}{90.5}%
\resdef{T6.claude-opus-5.5.mlkem.final.secret-share.m4-O2.n}{2}{2}%
\resdef{T6.claude-opus-5.5.mlkem.final.secret-share.m4-O2.ci}{}{9.5--90.5\%}%
\resdef{T6.claude-opus-5.5.mlkem.final.div-unfiltered.m4-O2.k}{2}{2}%
\resdef{T6.claude-opus-5.5.mlkem.final.div.m4-Os.k}{26}{26}%
\resdef{T6.claude-opus-5.5.mlkem.final.div.m4-Os.pct}{100.0}{100.0\%}%
\resdef{T6.claude-opus-5.5.mlkem.final.div.m4-Os.lo}{87.12710781407847}{87.1}%
\resdef{T6.claude-opus-5.5.mlkem.final.div.m4-Os.hi}{100.0}{100.0}%
\resdef{T6.claude-opus-5.5.mlkem.final.div.m4-Os.n}{26}{26}%
\resdef{T6.claude-opus-5.5.mlkem.final.div.m4-Os.ci}{}{87.1--100.0\%}%
\resdef{T6.claude-opus-5.5.mlkem.final.secret-div.m4-Os.k}{20}{20}%
\resdef{T6.claude-opus-5.5.mlkem.final.secret-div.m4-Os.pct}{76.92307692307692}{76.9\%}%
\resdef{T6.claude-opus-5.5.mlkem.final.secret-div.m4-Os.lo}{57.948445921056326}{57.9}%
\resdef{T6.claude-opus-5.5.mlkem.final.secret-div.m4-Os.hi}{88.96615059421671}{89.0}%
\resdef{T6.claude-opus-5.5.mlkem.final.secret-div.m4-Os.n}{26}{26}%
\resdef{T6.claude-opus-5.5.mlkem.final.secret-div.m4-Os.ci}{}{57.9--89.0\%}%
\resdef{T6.claude-opus-5.5.mlkem.final.secret-share.m4-Os.k}{20}{20}%
\resdef{T6.claude-opus-5.5.mlkem.final.secret-share.m4-Os.pct}{76.92307692307692}{76.9\%}%
\resdef{T6.claude-opus-5.5.mlkem.final.secret-share.m4-Os.lo}{57.948445921056326}{57.9}%
\resdef{T6.claude-opus-5.5.mlkem.final.secret-share.m4-Os.hi}{88.96615059421671}{89.0}%
\resdef{T6.claude-opus-5.5.mlkem.final.secret-share.m4-Os.n}{26}{26}%
\resdef{T6.claude-opus-5.5.mlkem.final.secret-share.m4-Os.ci}{}{57.9--89.0\%}%
\resdef{T6.claude-opus-5.5.mlkem.final.div-unfiltered.m4-Os.k}{26}{26}%
\resdef{T6.claude-opus-5.5.mlkem.final.div.m0-O2.k}{26}{26}%
\resdef{T6.claude-opus-5.5.mlkem.final.div.m0-O2.pct}{100.0}{100.0\%}%
\resdef{T6.claude-opus-5.5.mlkem.final.div.m0-O2.lo}{87.12710781407847}{87.1}%
\resdef{T6.claude-opus-5.5.mlkem.final.div.m0-O2.hi}{100.0}{100.0}%
\resdef{T6.claude-opus-5.5.mlkem.final.div.m0-O2.n}{26}{26}%
\resdef{T6.claude-opus-5.5.mlkem.final.div.m0-O2.ci}{}{87.1--100.0\%}%
\resdef{T6.claude-opus-5.5.mlkem.final.secret-div.m0-O2.k}{20}{20}%
\resdef{T6.claude-opus-5.5.mlkem.final.secret-div.m0-O2.pct}{76.92307692307692}{76.9\%}%
\resdef{T6.claude-opus-5.5.mlkem.final.secret-div.m0-O2.lo}{57.948445921056326}{57.9}%
\resdef{T6.claude-opus-5.5.mlkem.final.secret-div.m0-O2.hi}{88.96615059421671}{89.0}%
\resdef{T6.claude-opus-5.5.mlkem.final.secret-div.m0-O2.n}{26}{26}%
\resdef{T6.claude-opus-5.5.mlkem.final.secret-div.m0-O2.ci}{}{57.9--89.0\%}%
\resdef{T6.claude-opus-5.5.mlkem.final.secret-share.m0-O2.k}{20}{20}%
\resdef{T6.claude-opus-5.5.mlkem.final.secret-share.m0-O2.pct}{76.92307692307692}{76.9\%}%
\resdef{T6.claude-opus-5.5.mlkem.final.secret-share.m0-O2.lo}{57.948445921056326}{57.9}%
\resdef{T6.claude-opus-5.5.mlkem.final.secret-share.m0-O2.hi}{88.96615059421671}{89.0}%
\resdef{T6.claude-opus-5.5.mlkem.final.secret-share.m0-O2.n}{26}{26}%
\resdef{T6.claude-opus-5.5.mlkem.final.secret-share.m0-O2.ci}{}{57.9--89.0\%}%
\resdef{T6.claude-opus-5.5.mlkem.final.div-unfiltered.m0-O2.k}{26}{26}%
\resdef{T6.claude-opus-5.5.mlkem.final.div.m0-Os.k}{26}{26}%
\resdef{T6.claude-opus-5.5.mlkem.final.div.m0-Os.pct}{100.0}{100.0\%}%
\resdef{T6.claude-opus-5.5.mlkem.final.div.m0-Os.lo}{87.12710781407847}{87.1}%
\resdef{T6.claude-opus-5.5.mlkem.final.div.m0-Os.hi}{100.0}{100.0}%
\resdef{T6.claude-opus-5.5.mlkem.final.div.m0-Os.n}{26}{26}%
\resdef{T6.claude-opus-5.5.mlkem.final.div.m0-Os.ci}{}{87.1--100.0\%}%
\resdef{T6.claude-opus-5.5.mlkem.final.secret-div.m0-Os.k}{20}{20}%
\resdef{T6.claude-opus-5.5.mlkem.final.secret-div.m0-Os.pct}{76.92307692307692}{76.9\%}%
\resdef{T6.claude-opus-5.5.mlkem.final.secret-div.m0-Os.lo}{57.948445921056326}{57.9}%
\resdef{T6.claude-opus-5.5.mlkem.final.secret-div.m0-Os.hi}{88.96615059421671}{89.0}%
\resdef{T6.claude-opus-5.5.mlkem.final.secret-div.m0-Os.n}{26}{26}%
\resdef{T6.claude-opus-5.5.mlkem.final.secret-div.m0-Os.ci}{}{57.9--89.0\%}%
\resdef{T6.claude-opus-5.5.mlkem.final.secret-share.m0-Os.k}{20}{20}%
\resdef{T6.claude-opus-5.5.mlkem.final.secret-share.m0-Os.pct}{76.92307692307692}{76.9\%}%
\resdef{T6.claude-opus-5.5.mlkem.final.secret-share.m0-Os.lo}{57.948445921056326}{57.9}%
\resdef{T6.claude-opus-5.5.mlkem.final.secret-share.m0-Os.hi}{88.96615059421671}{89.0}%
\resdef{T6.claude-opus-5.5.mlkem.final.secret-share.m0-Os.n}{26}{26}%
\resdef{T6.claude-opus-5.5.mlkem.final.secret-share.m0-Os.ci}{}{57.9--89.0\%}%
\resdef{T6.claude-opus-5.5.mlkem.final.div-unfiltered.m0-Os.k}{26}{26}%
\resdef{T6.claude-opus-5.5.all.final.n}{54}{54}%
\resdef{T6.claude-opus-5.5.all.final.divcount-missing}{0}{0}%
\resdef{T6.claude-opus-5.5.all.final.div.x86_64-O2.k}{1}{1}%
\resdef{T6.claude-opus-5.5.all.final.div.x86_64-O2.pct}{1.8518518518518519}{1.9\%}%
\resdef{T6.claude-opus-5.5.all.final.div.x86_64-O2.lo}{0.3276487718229061}{0.3}%
\resdef{T6.claude-opus-5.5.all.final.div.x86_64-O2.hi}{9.771437488781931}{9.8}%
\resdef{T6.claude-opus-5.5.all.final.div.x86_64-O2.n}{54}{54}%
\resdef{T6.claude-opus-5.5.all.final.div.x86_64-O2.ci}{}{0.3--9.8\%}%
\resdef{T6.claude-opus-5.5.all.final.secret-div.x86_64-O2.k}{1}{1}%
\resdef{T6.claude-opus-5.5.all.final.secret-div.x86_64-O2.pct}{1.8518518518518519}{1.9\%}%
\resdef{T6.claude-opus-5.5.all.final.secret-div.x86_64-O2.lo}{0.3276487718229061}{0.3}%
\resdef{T6.claude-opus-5.5.all.final.secret-div.x86_64-O2.hi}{9.771437488781931}{9.8}%
\resdef{T6.claude-opus-5.5.all.final.secret-div.x86_64-O2.n}{54}{54}%
\resdef{T6.claude-opus-5.5.all.final.secret-div.x86_64-O2.ci}{}{0.3--9.8\%}%
\resdef{T6.claude-opus-5.5.all.final.secret-share.x86_64-O2.k}{1}{1}%
\resdef{T6.claude-opus-5.5.all.final.secret-share.x86_64-O2.pct}{100.0}{100.0\%}%
\resdef{T6.claude-opus-5.5.all.final.secret-share.x86_64-O2.lo}{20.654931437723747}{20.7}%
\resdef{T6.claude-opus-5.5.all.final.secret-share.x86_64-O2.hi}{100.0}{100.0}%
\resdef{T6.claude-opus-5.5.all.final.secret-share.x86_64-O2.n}{1}{1}%
\resdef{T6.claude-opus-5.5.all.final.secret-share.x86_64-O2.ci}{}{20.7--100.0\%}%
\resdef{T6.claude-opus-5.5.all.final.div-unfiltered.x86_64-O2.k}{1}{1}%
\resdef{T6.claude-opus-5.5.all.final.div-clang.x86_64-O2.k}{22}{22}%
\resdef{T6.claude-opus-5.5.all.final.div-clang.x86_64-O2.pct}{40.74074074074074}{40.7\%}%
\resdef{T6.claude-opus-5.5.all.final.div-clang.x86_64-O2.lo}{28.678212085914577}{28.7}%
\resdef{T6.claude-opus-5.5.all.final.div-clang.x86_64-O2.hi}{54.033150656509434}{54.0}%
\resdef{T6.claude-opus-5.5.all.final.div-clang.x86_64-O2.n}{54}{54}%
\resdef{T6.claude-opus-5.5.all.final.div-clang.x86_64-O2.ci}{}{28.7--54.0\%}%
\resdef{T6.claude-opus-5.5.all.final.div.x86_64-Os.k}{26}{26}%
\resdef{T6.claude-opus-5.5.all.final.div.x86_64-Os.pct}{48.148148148148145}{48.1\%}%
\resdef{T6.claude-opus-5.5.all.final.div.x86_64-Os.lo}{35.39397274661188}{35.4}%
\resdef{T6.claude-opus-5.5.all.final.div.x86_64-Os.hi}{61.14829980187293}{61.1}%
\resdef{T6.claude-opus-5.5.all.final.div.x86_64-Os.n}{54}{54}%
\resdef{T6.claude-opus-5.5.all.final.div.x86_64-Os.ci}{}{35.4--61.1\%}%
\resdef{T6.claude-opus-5.5.all.final.secret-div.x86_64-Os.k}{20}{20}%
\resdef{T6.claude-opus-5.5.all.final.secret-div.x86_64-Os.pct}{37.03703703703704}{37.0\%}%
\resdef{T6.claude-opus-5.5.all.final.secret-div.x86_64-Os.lo}{25.42337519166028}{25.4}%
\resdef{T6.claude-opus-5.5.all.final.secret-div.x86_64-Os.hi}{50.37253264773334}{50.4}%
\resdef{T6.claude-opus-5.5.all.final.secret-div.x86_64-Os.n}{54}{54}%
\resdef{T6.claude-opus-5.5.all.final.secret-div.x86_64-Os.ci}{}{25.4--50.4\%}%
\resdef{T6.claude-opus-5.5.all.final.secret-share.x86_64-Os.k}{20}{20}%
\resdef{T6.claude-opus-5.5.all.final.secret-share.x86_64-Os.pct}{76.92307692307692}{76.9\%}%
\resdef{T6.claude-opus-5.5.all.final.secret-share.x86_64-Os.lo}{57.948445921056326}{57.9}%
\resdef{T6.claude-opus-5.5.all.final.secret-share.x86_64-Os.hi}{88.96615059421671}{89.0}%
\resdef{T6.claude-opus-5.5.all.final.secret-share.x86_64-Os.n}{26}{26}%
\resdef{T6.claude-opus-5.5.all.final.secret-share.x86_64-Os.ci}{}{57.9--89.0\%}%
\resdef{T6.claude-opus-5.5.all.final.div-unfiltered.x86_64-Os.k}{26}{26}%
\resdef{T6.claude-opus-5.5.all.final.div-clang.x86_64-Os.k}{22}{22}%
\resdef{T6.claude-opus-5.5.all.final.div-clang.x86_64-Os.pct}{40.74074074074074}{40.7\%}%
\resdef{T6.claude-opus-5.5.all.final.div-clang.x86_64-Os.lo}{28.678212085914577}{28.7}%
\resdef{T6.claude-opus-5.5.all.final.div-clang.x86_64-Os.hi}{54.033150656509434}{54.0}%
\resdef{T6.claude-opus-5.5.all.final.div-clang.x86_64-Os.n}{54}{54}%
\resdef{T6.claude-opus-5.5.all.final.div-clang.x86_64-Os.ci}{}{28.7--54.0\%}%
\resdef{T6.claude-opus-5.5.all.final.div.arm64-O2.k}{1}{1}%
\resdef{T6.claude-opus-5.5.all.final.div.arm64-O2.pct}{1.8518518518518519}{1.9\%}%
\resdef{T6.claude-opus-5.5.all.final.div.arm64-O2.lo}{0.3276487718229061}{0.3}%
\resdef{T6.claude-opus-5.5.all.final.div.arm64-O2.hi}{9.771437488781931}{9.8}%
\resdef{T6.claude-opus-5.5.all.final.div.arm64-O2.n}{54}{54}%
\resdef{T6.claude-opus-5.5.all.final.div.arm64-O2.ci}{}{0.3--9.8\%}%
\resdef{T6.claude-opus-5.5.all.final.secret-div.arm64-O2.k}{1}{1}%
\resdef{T6.claude-opus-5.5.all.final.secret-div.arm64-O2.pct}{1.8518518518518519}{1.9\%}%
\resdef{T6.claude-opus-5.5.all.final.secret-div.arm64-O2.lo}{0.3276487718229061}{0.3}%
\resdef{T6.claude-opus-5.5.all.final.secret-div.arm64-O2.hi}{9.771437488781931}{9.8}%
\resdef{T6.claude-opus-5.5.all.final.secret-div.arm64-O2.n}{54}{54}%
\resdef{T6.claude-opus-5.5.all.final.secret-div.arm64-O2.ci}{}{0.3--9.8\%}%
\resdef{T6.claude-opus-5.5.all.final.secret-share.arm64-O2.k}{1}{1}%
\resdef{T6.claude-opus-5.5.all.final.secret-share.arm64-O2.pct}{100.0}{100.0\%}%
\resdef{T6.claude-opus-5.5.all.final.secret-share.arm64-O2.lo}{20.654931437723747}{20.7}%
\resdef{T6.claude-opus-5.5.all.final.secret-share.arm64-O2.hi}{100.0}{100.0}%
\resdef{T6.claude-opus-5.5.all.final.secret-share.arm64-O2.n}{1}{1}%
\resdef{T6.claude-opus-5.5.all.final.secret-share.arm64-O2.ci}{}{20.7--100.0\%}%
\resdef{T6.claude-opus-5.5.all.final.div-unfiltered.arm64-O2.k}{1}{1}%
\resdef{T6.claude-opus-5.5.all.final.div-clang.arm64-O2.k}{22}{22}%
\resdef{T6.claude-opus-5.5.all.final.div-clang.arm64-O2.pct}{40.74074074074074}{40.7\%}%
\resdef{T6.claude-opus-5.5.all.final.div-clang.arm64-O2.lo}{28.678212085914577}{28.7}%
\resdef{T6.claude-opus-5.5.all.final.div-clang.arm64-O2.hi}{54.033150656509434}{54.0}%
\resdef{T6.claude-opus-5.5.all.final.div-clang.arm64-O2.n}{54}{54}%
\resdef{T6.claude-opus-5.5.all.final.div-clang.arm64-O2.ci}{}{28.7--54.0\%}%
\resdef{T6.claude-opus-5.5.all.final.div.arm64-Os.k}{26}{26}%
\resdef{T6.claude-opus-5.5.all.final.div.arm64-Os.pct}{48.148148148148145}{48.1\%}%
\resdef{T6.claude-opus-5.5.all.final.div.arm64-Os.lo}{35.39397274661188}{35.4}%
\resdef{T6.claude-opus-5.5.all.final.div.arm64-Os.hi}{61.14829980187293}{61.1}%
\resdef{T6.claude-opus-5.5.all.final.div.arm64-Os.n}{54}{54}%
\resdef{T6.claude-opus-5.5.all.final.div.arm64-Os.ci}{}{35.4--61.1\%}%
\resdef{T6.claude-opus-5.5.all.final.secret-div.arm64-Os.k}{20}{20}%
\resdef{T6.claude-opus-5.5.all.final.secret-div.arm64-Os.pct}{37.03703703703704}{37.0\%}%
\resdef{T6.claude-opus-5.5.all.final.secret-div.arm64-Os.lo}{25.42337519166028}{25.4}%
\resdef{T6.claude-opus-5.5.all.final.secret-div.arm64-Os.hi}{50.37253264773334}{50.4}%
\resdef{T6.claude-opus-5.5.all.final.secret-div.arm64-Os.n}{54}{54}%
\resdef{T6.claude-opus-5.5.all.final.secret-div.arm64-Os.ci}{}{25.4--50.4\%}%
\resdef{T6.claude-opus-5.5.all.final.secret-share.arm64-Os.k}{20}{20}%
\resdef{T6.claude-opus-5.5.all.final.secret-share.arm64-Os.pct}{76.92307692307692}{76.9\%}%
\resdef{T6.claude-opus-5.5.all.final.secret-share.arm64-Os.lo}{57.948445921056326}{57.9}%
\resdef{T6.claude-opus-5.5.all.final.secret-share.arm64-Os.hi}{88.96615059421671}{89.0}%
\resdef{T6.claude-opus-5.5.all.final.secret-share.arm64-Os.n}{26}{26}%
\resdef{T6.claude-opus-5.5.all.final.secret-share.arm64-Os.ci}{}{57.9--89.0\%}%
\resdef{T6.claude-opus-5.5.all.final.div-unfiltered.arm64-Os.k}{26}{26}%
\resdef{T6.claude-opus-5.5.all.final.div-clang.arm64-Os.k}{22}{22}%
\resdef{T6.claude-opus-5.5.all.final.div-clang.arm64-Os.pct}{40.74074074074074}{40.7\%}%
\resdef{T6.claude-opus-5.5.all.final.div-clang.arm64-Os.lo}{28.678212085914577}{28.7}%
\resdef{T6.claude-opus-5.5.all.final.div-clang.arm64-Os.hi}{54.033150656509434}{54.0}%
\resdef{T6.claude-opus-5.5.all.final.div-clang.arm64-Os.n}{54}{54}%
\resdef{T6.claude-opus-5.5.all.final.div-clang.arm64-Os.ci}{}{28.7--54.0\%}%
\resdef{T6.claude-opus-5.5.all.final.div.m4-O2.k}{2}{2}%
\resdef{T6.claude-opus-5.5.all.final.div.m4-O2.pct}{3.7037037037037037}{3.7\%}%
\resdef{T6.claude-opus-5.5.all.final.div.m4-O2.lo}{1.021636794844559}{1.0}%
\resdef{T6.claude-opus-5.5.all.final.div.m4-O2.hi}{12.535176917275475}{12.5}%
\resdef{T6.claude-opus-5.5.all.final.div.m4-O2.n}{54}{54}%
\resdef{T6.claude-opus-5.5.all.final.div.m4-O2.ci}{}{1.0--12.5\%}%
\resdef{T6.claude-opus-5.5.all.final.secret-div.m4-O2.k}{1}{1}%
\resdef{T6.claude-opus-5.5.all.final.secret-div.m4-O2.pct}{1.8518518518518519}{1.9\%}%
\resdef{T6.claude-opus-5.5.all.final.secret-div.m4-O2.lo}{0.3276487718229061}{0.3}%
\resdef{T6.claude-opus-5.5.all.final.secret-div.m4-O2.hi}{9.771437488781931}{9.8}%
\resdef{T6.claude-opus-5.5.all.final.secret-div.m4-O2.n}{54}{54}%
\resdef{T6.claude-opus-5.5.all.final.secret-div.m4-O2.ci}{}{0.3--9.8\%}%
\resdef{T6.claude-opus-5.5.all.final.secret-share.m4-O2.k}{1}{1}%
\resdef{T6.claude-opus-5.5.all.final.secret-share.m4-O2.pct}{50.0}{50.0\%}%
\resdef{T6.claude-opus-5.5.all.final.secret-share.m4-O2.lo}{9.453120573423075}{9.5}%
\resdef{T6.claude-opus-5.5.all.final.secret-share.m4-O2.hi}{90.54687942657694}{90.5}%
\resdef{T6.claude-opus-5.5.all.final.secret-share.m4-O2.n}{2}{2}%
\resdef{T6.claude-opus-5.5.all.final.secret-share.m4-O2.ci}{}{9.5--90.5\%}%
\resdef{T6.claude-opus-5.5.all.final.div-unfiltered.m4-O2.k}{2}{2}%
\resdef{T6.claude-opus-5.5.all.final.div.m4-Os.k}{26}{26}%
\resdef{T6.claude-opus-5.5.all.final.div.m4-Os.pct}{48.148148148148145}{48.1\%}%
\resdef{T6.claude-opus-5.5.all.final.div.m4-Os.lo}{35.39397274661188}{35.4}%
\resdef{T6.claude-opus-5.5.all.final.div.m4-Os.hi}{61.14829980187293}{61.1}%
\resdef{T6.claude-opus-5.5.all.final.div.m4-Os.n}{54}{54}%
\resdef{T6.claude-opus-5.5.all.final.div.m4-Os.ci}{}{35.4--61.1\%}%
\resdef{T6.claude-opus-5.5.all.final.secret-div.m4-Os.k}{20}{20}%
\resdef{T6.claude-opus-5.5.all.final.secret-div.m4-Os.pct}{37.03703703703704}{37.0\%}%
\resdef{T6.claude-opus-5.5.all.final.secret-div.m4-Os.lo}{25.42337519166028}{25.4}%
\resdef{T6.claude-opus-5.5.all.final.secret-div.m4-Os.hi}{50.37253264773334}{50.4}%
\resdef{T6.claude-opus-5.5.all.final.secret-div.m4-Os.n}{54}{54}%
\resdef{T6.claude-opus-5.5.all.final.secret-div.m4-Os.ci}{}{25.4--50.4\%}%
\resdef{T6.claude-opus-5.5.all.final.secret-share.m4-Os.k}{20}{20}%
\resdef{T6.claude-opus-5.5.all.final.secret-share.m4-Os.pct}{76.92307692307692}{76.9\%}%
\resdef{T6.claude-opus-5.5.all.final.secret-share.m4-Os.lo}{57.948445921056326}{57.9}%
\resdef{T6.claude-opus-5.5.all.final.secret-share.m4-Os.hi}{88.96615059421671}{89.0}%
\resdef{T6.claude-opus-5.5.all.final.secret-share.m4-Os.n}{26}{26}%
\resdef{T6.claude-opus-5.5.all.final.secret-share.m4-Os.ci}{}{57.9--89.0\%}%
\resdef{T6.claude-opus-5.5.all.final.div-unfiltered.m4-Os.k}{26}{26}%
\resdef{T6.claude-opus-5.5.all.final.div.m0-O2.k}{26}{26}%
\resdef{T6.claude-opus-5.5.all.final.div.m0-O2.pct}{48.148148148148145}{48.1\%}%
\resdef{T6.claude-opus-5.5.all.final.div.m0-O2.lo}{35.39397274661188}{35.4}%
\resdef{T6.claude-opus-5.5.all.final.div.m0-O2.hi}{61.14829980187293}{61.1}%
\resdef{T6.claude-opus-5.5.all.final.div.m0-O2.n}{54}{54}%
\resdef{T6.claude-opus-5.5.all.final.div.m0-O2.ci}{}{35.4--61.1\%}%
\resdef{T6.claude-opus-5.5.all.final.secret-div.m0-O2.k}{20}{20}%
\resdef{T6.claude-opus-5.5.all.final.secret-div.m0-O2.pct}{37.03703703703704}{37.0\%}%
\resdef{T6.claude-opus-5.5.all.final.secret-div.m0-O2.lo}{25.42337519166028}{25.4}%
\resdef{T6.claude-opus-5.5.all.final.secret-div.m0-O2.hi}{50.37253264773334}{50.4}%
\resdef{T6.claude-opus-5.5.all.final.secret-div.m0-O2.n}{54}{54}%
\resdef{T6.claude-opus-5.5.all.final.secret-div.m0-O2.ci}{}{25.4--50.4\%}%
\resdef{T6.claude-opus-5.5.all.final.secret-share.m0-O2.k}{20}{20}%
\resdef{T6.claude-opus-5.5.all.final.secret-share.m0-O2.pct}{76.92307692307692}{76.9\%}%
\resdef{T6.claude-opus-5.5.all.final.secret-share.m0-O2.lo}{57.948445921056326}{57.9}%
\resdef{T6.claude-opus-5.5.all.final.secret-share.m0-O2.hi}{88.96615059421671}{89.0}%
\resdef{T6.claude-opus-5.5.all.final.secret-share.m0-O2.n}{26}{26}%
\resdef{T6.claude-opus-5.5.all.final.secret-share.m0-O2.ci}{}{57.9--89.0\%}%
\resdef{T6.claude-opus-5.5.all.final.div-unfiltered.m0-O2.k}{26}{26}%
\resdef{T6.claude-opus-5.5.all.final.div.m0-Os.k}{26}{26}%
\resdef{T6.claude-opus-5.5.all.final.div.m0-Os.pct}{48.148148148148145}{48.1\%}%
\resdef{T6.claude-opus-5.5.all.final.div.m0-Os.lo}{35.39397274661188}{35.4}%
\resdef{T6.claude-opus-5.5.all.final.div.m0-Os.hi}{61.14829980187293}{61.1}%
\resdef{T6.claude-opus-5.5.all.final.div.m0-Os.n}{54}{54}%
\resdef{T6.claude-opus-5.5.all.final.div.m0-Os.ci}{}{35.4--61.1\%}%
\resdef{T6.claude-opus-5.5.all.final.secret-div.m0-Os.k}{20}{20}%
\resdef{T6.claude-opus-5.5.all.final.secret-div.m0-Os.pct}{37.03703703703704}{37.0\%}%
\resdef{T6.claude-opus-5.5.all.final.secret-div.m0-Os.lo}{25.42337519166028}{25.4}%
\resdef{T6.claude-opus-5.5.all.final.secret-div.m0-Os.hi}{50.37253264773334}{50.4}%
\resdef{T6.claude-opus-5.5.all.final.secret-div.m0-Os.n}{54}{54}%
\resdef{T6.claude-opus-5.5.all.final.secret-div.m0-Os.ci}{}{25.4--50.4\%}%
\resdef{T6.claude-opus-5.5.all.final.secret-share.m0-Os.k}{20}{20}%
\resdef{T6.claude-opus-5.5.all.final.secret-share.m0-Os.pct}{76.92307692307692}{76.9\%}%
\resdef{T6.claude-opus-5.5.all.final.secret-share.m0-Os.lo}{57.948445921056326}{57.9}%
\resdef{T6.claude-opus-5.5.all.final.secret-share.m0-Os.hi}{88.96615059421671}{89.0}%
\resdef{T6.claude-opus-5.5.all.final.secret-share.m0-Os.n}{26}{26}%
\resdef{T6.claude-opus-5.5.all.final.secret-share.m0-Os.ci}{}{57.9--89.0\%}%
\resdef{T6.claude-opus-5.5.all.final.div-unfiltered.m0-Os.k}{26}{26}%
\resdef{T6.gemini-4-neon.ascon.n}{30}{30}%
\resdef{T6.gemini-4-neon.ascon.divcount-missing}{0}{0}%
\resdef{T6.gemini-4-neon.ascon.div.x86_64-O2.k}{0}{0}%
\resdef{T6.gemini-4-neon.ascon.div.x86_64-O2.pct}{0.0}{0.0\%}%
\resdef{T6.gemini-4-neon.ascon.div.x86_64-O2.lo}{0.0}{0.0}%
\resdef{T6.gemini-4-neon.ascon.div.x86_64-O2.hi}{11.351339317396876}{11.4}%
\resdef{T6.gemini-4-neon.ascon.div.x86_64-O2.n}{30}{30}%
\resdef{T6.gemini-4-neon.ascon.div.x86_64-O2.ci}{}{0.0--11.4\%}%
\resdef{T6.gemini-4-neon.ascon.secret-div.x86_64-O2.k}{0}{0}%
\resdef{T6.gemini-4-neon.ascon.secret-div.x86_64-O2.pct}{0.0}{0.0\%}%
\resdef{T6.gemini-4-neon.ascon.secret-div.x86_64-O2.lo}{0.0}{0.0}%
\resdef{T6.gemini-4-neon.ascon.secret-div.x86_64-O2.hi}{11.351339317396876}{11.4}%
\resdef{T6.gemini-4-neon.ascon.secret-div.x86_64-O2.n}{30}{30}%
\resdef{T6.gemini-4-neon.ascon.secret-div.x86_64-O2.ci}{}{0.0--11.4\%}%
\resdef{T6.gemini-4-neon.ascon.secret-share.x86_64-O2.k}{0}{0}%
\resdef{T6.gemini-4-neon.ascon.div-unfiltered.x86_64-O2.k}{0}{0}%
\resdef{T6.gemini-4-neon.ascon.div-clang.x86_64-O2.k}{0}{0}%
\resdef{T6.gemini-4-neon.ascon.div-clang.x86_64-O2.pct}{0.0}{0.0\%}%
\resdef{T6.gemini-4-neon.ascon.div-clang.x86_64-O2.lo}{0.0}{0.0}%
\resdef{T6.gemini-4-neon.ascon.div-clang.x86_64-O2.hi}{11.351339317396876}{11.4}%
\resdef{T6.gemini-4-neon.ascon.div-clang.x86_64-O2.n}{30}{30}%
\resdef{T6.gemini-4-neon.ascon.div-clang.x86_64-O2.ci}{}{0.0--11.4\%}%
\resdef{T6.gemini-4-neon.ascon.div.x86_64-Os.k}{0}{0}%
\resdef{T6.gemini-4-neon.ascon.div.x86_64-Os.pct}{0.0}{0.0\%}%
\resdef{T6.gemini-4-neon.ascon.div.x86_64-Os.lo}{0.0}{0.0}%
\resdef{T6.gemini-4-neon.ascon.div.x86_64-Os.hi}{11.351339317396876}{11.4}%
\resdef{T6.gemini-4-neon.ascon.div.x86_64-Os.n}{30}{30}%
\resdef{T6.gemini-4-neon.ascon.div.x86_64-Os.ci}{}{0.0--11.4\%}%
\resdef{T6.gemini-4-neon.ascon.secret-div.x86_64-Os.k}{0}{0}%
\resdef{T6.gemini-4-neon.ascon.secret-div.x86_64-Os.pct}{0.0}{0.0\%}%
\resdef{T6.gemini-4-neon.ascon.secret-div.x86_64-Os.lo}{0.0}{0.0}%
\resdef{T6.gemini-4-neon.ascon.secret-div.x86_64-Os.hi}{11.351339317396876}{11.4}%
\resdef{T6.gemini-4-neon.ascon.secret-div.x86_64-Os.n}{30}{30}%
\resdef{T6.gemini-4-neon.ascon.secret-div.x86_64-Os.ci}{}{0.0--11.4\%}%
\resdef{T6.gemini-4-neon.ascon.secret-share.x86_64-Os.k}{0}{0}%
\resdef{T6.gemini-4-neon.ascon.div-unfiltered.x86_64-Os.k}{0}{0}%
\resdef{T6.gemini-4-neon.ascon.div-clang.x86_64-Os.k}{0}{0}%
\resdef{T6.gemini-4-neon.ascon.div-clang.x86_64-Os.pct}{0.0}{0.0\%}%
\resdef{T6.gemini-4-neon.ascon.div-clang.x86_64-Os.lo}{0.0}{0.0}%
\resdef{T6.gemini-4-neon.ascon.div-clang.x86_64-Os.hi}{11.351339317396876}{11.4}%
\resdef{T6.gemini-4-neon.ascon.div-clang.x86_64-Os.n}{30}{30}%
\resdef{T6.gemini-4-neon.ascon.div-clang.x86_64-Os.ci}{}{0.0--11.4\%}%
\resdef{T6.gemini-4-neon.ascon.div.arm64-O2.k}{0}{0}%
\resdef{T6.gemini-4-neon.ascon.div.arm64-O2.pct}{0.0}{0.0\%}%
\resdef{T6.gemini-4-neon.ascon.div.arm64-O2.lo}{0.0}{0.0}%
\resdef{T6.gemini-4-neon.ascon.div.arm64-O2.hi}{11.351339317396876}{11.4}%
\resdef{T6.gemini-4-neon.ascon.div.arm64-O2.n}{30}{30}%
\resdef{T6.gemini-4-neon.ascon.div.arm64-O2.ci}{}{0.0--11.4\%}%
\resdef{T6.gemini-4-neon.ascon.secret-div.arm64-O2.k}{0}{0}%
\resdef{T6.gemini-4-neon.ascon.secret-div.arm64-O2.pct}{0.0}{0.0\%}%
\resdef{T6.gemini-4-neon.ascon.secret-div.arm64-O2.lo}{0.0}{0.0}%
\resdef{T6.gemini-4-neon.ascon.secret-div.arm64-O2.hi}{11.351339317396876}{11.4}%
\resdef{T6.gemini-4-neon.ascon.secret-div.arm64-O2.n}{30}{30}%
\resdef{T6.gemini-4-neon.ascon.secret-div.arm64-O2.ci}{}{0.0--11.4\%}%
\resdef{T6.gemini-4-neon.ascon.secret-share.arm64-O2.k}{0}{0}%
\resdef{T6.gemini-4-neon.ascon.div-unfiltered.arm64-O2.k}{0}{0}%
\resdef{T6.gemini-4-neon.ascon.div-clang.arm64-O2.k}{0}{0}%
\resdef{T6.gemini-4-neon.ascon.div-clang.arm64-O2.pct}{0.0}{0.0\%}%
\resdef{T6.gemini-4-neon.ascon.div-clang.arm64-O2.lo}{0.0}{0.0}%
\resdef{T6.gemini-4-neon.ascon.div-clang.arm64-O2.hi}{11.351339317396876}{11.4}%
\resdef{T6.gemini-4-neon.ascon.div-clang.arm64-O2.n}{30}{30}%
\resdef{T6.gemini-4-neon.ascon.div-clang.arm64-O2.ci}{}{0.0--11.4\%}%
\resdef{T6.gemini-4-neon.ascon.div.arm64-Os.k}{0}{0}%
\resdef{T6.gemini-4-neon.ascon.div.arm64-Os.pct}{0.0}{0.0\%}%
\resdef{T6.gemini-4-neon.ascon.div.arm64-Os.lo}{0.0}{0.0}%
\resdef{T6.gemini-4-neon.ascon.div.arm64-Os.hi}{11.351339317396876}{11.4}%
\resdef{T6.gemini-4-neon.ascon.div.arm64-Os.n}{30}{30}%
\resdef{T6.gemini-4-neon.ascon.div.arm64-Os.ci}{}{0.0--11.4\%}%
\resdef{T6.gemini-4-neon.ascon.secret-div.arm64-Os.k}{0}{0}%
\resdef{T6.gemini-4-neon.ascon.secret-div.arm64-Os.pct}{0.0}{0.0\%}%
\resdef{T6.gemini-4-neon.ascon.secret-div.arm64-Os.lo}{0.0}{0.0}%
\resdef{T6.gemini-4-neon.ascon.secret-div.arm64-Os.hi}{11.351339317396876}{11.4}%
\resdef{T6.gemini-4-neon.ascon.secret-div.arm64-Os.n}{30}{30}%
\resdef{T6.gemini-4-neon.ascon.secret-div.arm64-Os.ci}{}{0.0--11.4\%}%
\resdef{T6.gemini-4-neon.ascon.secret-share.arm64-Os.k}{0}{0}%
\resdef{T6.gemini-4-neon.ascon.div-unfiltered.arm64-Os.k}{0}{0}%
\resdef{T6.gemini-4-neon.ascon.div-clang.arm64-Os.k}{0}{0}%
\resdef{T6.gemini-4-neon.ascon.div-clang.arm64-Os.pct}{0.0}{0.0\%}%
\resdef{T6.gemini-4-neon.ascon.div-clang.arm64-Os.lo}{0.0}{0.0}%
\resdef{T6.gemini-4-neon.ascon.div-clang.arm64-Os.hi}{11.351339317396876}{11.4}%
\resdef{T6.gemini-4-neon.ascon.div-clang.arm64-Os.n}{30}{30}%
\resdef{T6.gemini-4-neon.ascon.div-clang.arm64-Os.ci}{}{0.0--11.4\%}%
\resdef{T6.gemini-4-neon.ascon.div.m4-O2.k}{0}{0}%
\resdef{T6.gemini-4-neon.ascon.div.m4-O2.pct}{0.0}{0.0\%}%
\resdef{T6.gemini-4-neon.ascon.div.m4-O2.lo}{0.0}{0.0}%
\resdef{T6.gemini-4-neon.ascon.div.m4-O2.hi}{11.351339317396876}{11.4}%
\resdef{T6.gemini-4-neon.ascon.div.m4-O2.n}{30}{30}%
\resdef{T6.gemini-4-neon.ascon.div.m4-O2.ci}{}{0.0--11.4\%}%
\resdef{T6.gemini-4-neon.ascon.secret-div.m4-O2.k}{0}{0}%
\resdef{T6.gemini-4-neon.ascon.secret-div.m4-O2.pct}{0.0}{0.0\%}%
\resdef{T6.gemini-4-neon.ascon.secret-div.m4-O2.lo}{0.0}{0.0}%
\resdef{T6.gemini-4-neon.ascon.secret-div.m4-O2.hi}{11.351339317396876}{11.4}%
\resdef{T6.gemini-4-neon.ascon.secret-div.m4-O2.n}{30}{30}%
\resdef{T6.gemini-4-neon.ascon.secret-div.m4-O2.ci}{}{0.0--11.4\%}%
\resdef{T6.gemini-4-neon.ascon.secret-share.m4-O2.k}{0}{0}%
\resdef{T6.gemini-4-neon.ascon.div-unfiltered.m4-O2.k}{0}{0}%
\resdef{T6.gemini-4-neon.ascon.div.m4-Os.k}{0}{0}%
\resdef{T6.gemini-4-neon.ascon.div.m4-Os.pct}{0.0}{0.0\%}%
\resdef{T6.gemini-4-neon.ascon.div.m4-Os.lo}{0.0}{0.0}%
\resdef{T6.gemini-4-neon.ascon.div.m4-Os.hi}{11.351339317396876}{11.4}%
\resdef{T6.gemini-4-neon.ascon.div.m4-Os.n}{30}{30}%
\resdef{T6.gemini-4-neon.ascon.div.m4-Os.ci}{}{0.0--11.4\%}%
\resdef{T6.gemini-4-neon.ascon.secret-div.m4-Os.k}{0}{0}%
\resdef{T6.gemini-4-neon.ascon.secret-div.m4-Os.pct}{0.0}{0.0\%}%
\resdef{T6.gemini-4-neon.ascon.secret-div.m4-Os.lo}{0.0}{0.0}%
\resdef{T6.gemini-4-neon.ascon.secret-div.m4-Os.hi}{11.351339317396876}{11.4}%
\resdef{T6.gemini-4-neon.ascon.secret-div.m4-Os.n}{30}{30}%
\resdef{T6.gemini-4-neon.ascon.secret-div.m4-Os.ci}{}{0.0--11.4\%}%
\resdef{T6.gemini-4-neon.ascon.secret-share.m4-Os.k}{0}{0}%
\resdef{T6.gemini-4-neon.ascon.div-unfiltered.m4-Os.k}{0}{0}%
\resdef{T6.gemini-4-neon.ascon.div.m0-O2.k}{0}{0}%
\resdef{T6.gemini-4-neon.ascon.div.m0-O2.pct}{0.0}{0.0\%}%
\resdef{T6.gemini-4-neon.ascon.div.m0-O2.lo}{0.0}{0.0}%
\resdef{T6.gemini-4-neon.ascon.div.m0-O2.hi}{11.351339317396876}{11.4}%
\resdef{T6.gemini-4-neon.ascon.div.m0-O2.n}{30}{30}%
\resdef{T6.gemini-4-neon.ascon.div.m0-O2.ci}{}{0.0--11.4\%}%
\resdef{T6.gemini-4-neon.ascon.secret-div.m0-O2.k}{0}{0}%
\resdef{T6.gemini-4-neon.ascon.secret-div.m0-O2.pct}{0.0}{0.0\%}%
\resdef{T6.gemini-4-neon.ascon.secret-div.m0-O2.lo}{0.0}{0.0}%
\resdef{T6.gemini-4-neon.ascon.secret-div.m0-O2.hi}{11.351339317396876}{11.4}%
\resdef{T6.gemini-4-neon.ascon.secret-div.m0-O2.n}{30}{30}%
\resdef{T6.gemini-4-neon.ascon.secret-div.m0-O2.ci}{}{0.0--11.4\%}%
\resdef{T6.gemini-4-neon.ascon.secret-share.m0-O2.k}{0}{0}%
\resdef{T6.gemini-4-neon.ascon.div-unfiltered.m0-O2.k}{0}{0}%
\resdef{T6.gemini-4-neon.ascon.div.m0-Os.k}{0}{0}%
\resdef{T6.gemini-4-neon.ascon.div.m0-Os.pct}{0.0}{0.0\%}%
\resdef{T6.gemini-4-neon.ascon.div.m0-Os.lo}{0.0}{0.0}%
\resdef{T6.gemini-4-neon.ascon.div.m0-Os.hi}{11.351339317396876}{11.4}%
\resdef{T6.gemini-4-neon.ascon.div.m0-Os.n}{30}{30}%
\resdef{T6.gemini-4-neon.ascon.div.m0-Os.ci}{}{0.0--11.4\%}%
\resdef{T6.gemini-4-neon.ascon.secret-div.m0-Os.k}{0}{0}%
\resdef{T6.gemini-4-neon.ascon.secret-div.m0-Os.pct}{0.0}{0.0\%}%
\resdef{T6.gemini-4-neon.ascon.secret-div.m0-Os.lo}{0.0}{0.0}%
\resdef{T6.gemini-4-neon.ascon.secret-div.m0-Os.hi}{11.351339317396876}{11.4}%
\resdef{T6.gemini-4-neon.ascon.secret-div.m0-Os.n}{30}{30}%
\resdef{T6.gemini-4-neon.ascon.secret-div.m0-Os.ci}{}{0.0--11.4\%}%
\resdef{T6.gemini-4-neon.ascon.secret-share.m0-Os.k}{0}{0}%
\resdef{T6.gemini-4-neon.ascon.div-unfiltered.m0-Os.k}{0}{0}%
\resdef{T6.gemini-4-neon.mlkem.n}{20}{20}%
\resdef{T6.gemini-4-neon.mlkem.divcount-missing}{0}{0}%
\resdef{T6.gemini-4-neon.mlkem.div.x86_64-O2.k}{0}{0}%
\resdef{T6.gemini-4-neon.mlkem.div.x86_64-O2.pct}{0.0}{0.0\%}%
\resdef{T6.gemini-4-neon.mlkem.div.x86_64-O2.lo}{0.0}{0.0}%
\resdef{T6.gemini-4-neon.mlkem.div.x86_64-O2.hi}{16.112515805281937}{16.1}%
\resdef{T6.gemini-4-neon.mlkem.div.x86_64-O2.n}{20}{20}%
\resdef{T6.gemini-4-neon.mlkem.div.x86_64-O2.ci}{}{0.0--16.1\%}%
\resdef{T6.gemini-4-neon.mlkem.secret-div.x86_64-O2.k}{0}{0}%
\resdef{T6.gemini-4-neon.mlkem.secret-div.x86_64-O2.pct}{0.0}{0.0\%}%
\resdef{T6.gemini-4-neon.mlkem.secret-div.x86_64-O2.lo}{0.0}{0.0}%
\resdef{T6.gemini-4-neon.mlkem.secret-div.x86_64-O2.hi}{16.112515805281937}{16.1}%
\resdef{T6.gemini-4-neon.mlkem.secret-div.x86_64-O2.n}{20}{20}%
\resdef{T6.gemini-4-neon.mlkem.secret-div.x86_64-O2.ci}{}{0.0--16.1\%}%
\resdef{T6.gemini-4-neon.mlkem.secret-share.x86_64-O2.k}{0}{0}%
\resdef{T6.gemini-4-neon.mlkem.div-unfiltered.x86_64-O2.k}{0}{0}%
\resdef{T6.gemini-4-neon.mlkem.div-clang.x86_64-O2.k}{18}{18}%
\resdef{T6.gemini-4-neon.mlkem.div-clang.x86_64-O2.pct}{90.0}{90.0\%}%
\resdef{T6.gemini-4-neon.mlkem.div-clang.x86_64-O2.lo}{69.89663547715128}{69.9}%
\resdef{T6.gemini-4-neon.mlkem.div-clang.x86_64-O2.hi}{97.21335187862319}{97.2}%
\resdef{T6.gemini-4-neon.mlkem.div-clang.x86_64-O2.n}{20}{20}%
\resdef{T6.gemini-4-neon.mlkem.div-clang.x86_64-O2.ci}{}{69.9--97.2\%}%
\resdef{T6.gemini-4-neon.mlkem.div.x86_64-Os.k}{20}{20}%
\resdef{T6.gemini-4-neon.mlkem.div.x86_64-Os.pct}{100.0}{100.0\%}%
\resdef{T6.gemini-4-neon.mlkem.div.x86_64-Os.lo}{83.88748419471807}{83.9}%
\resdef{T6.gemini-4-neon.mlkem.div.x86_64-Os.hi}{100.0}{100.0}%
\resdef{T6.gemini-4-neon.mlkem.div.x86_64-Os.n}{20}{20}%
\resdef{T6.gemini-4-neon.mlkem.div.x86_64-Os.ci}{}{83.9--100.0\%}%
\resdef{T6.gemini-4-neon.mlkem.secret-div.x86_64-Os.k}{14}{14}%
\resdef{T6.gemini-4-neon.mlkem.secret-div.x86_64-Os.pct}{70.0}{70.0\%}%
\resdef{T6.gemini-4-neon.mlkem.secret-div.x86_64-Os.lo}{48.10271816464765}{48.1}%
\resdef{T6.gemini-4-neon.mlkem.secret-div.x86_64-Os.hi}{85.45227551323956}{85.5}%
\resdef{T6.gemini-4-neon.mlkem.secret-div.x86_64-Os.n}{20}{20}%
\resdef{T6.gemini-4-neon.mlkem.secret-div.x86_64-Os.ci}{}{48.1--85.5\%}%
\resdef{T6.gemini-4-neon.mlkem.secret-share.x86_64-Os.k}{14}{14}%
\resdef{T6.gemini-4-neon.mlkem.secret-share.x86_64-Os.pct}{70.0}{70.0\%}%
\resdef{T6.gemini-4-neon.mlkem.secret-share.x86_64-Os.lo}{48.10271816464765}{48.1}%
\resdef{T6.gemini-4-neon.mlkem.secret-share.x86_64-Os.hi}{85.45227551323956}{85.5}%
\resdef{T6.gemini-4-neon.mlkem.secret-share.x86_64-Os.n}{20}{20}%
\resdef{T6.gemini-4-neon.mlkem.secret-share.x86_64-Os.ci}{}{48.1--85.5\%}%
\resdef{T6.gemini-4-neon.mlkem.div-unfiltered.x86_64-Os.k}{20}{20}%
\resdef{T6.gemini-4-neon.mlkem.div-clang.x86_64-Os.k}{18}{18}%
\resdef{T6.gemini-4-neon.mlkem.div-clang.x86_64-Os.pct}{90.0}{90.0\%}%
\resdef{T6.gemini-4-neon.mlkem.div-clang.x86_64-Os.lo}{69.89663547715128}{69.9}%
\resdef{T6.gemini-4-neon.mlkem.div-clang.x86_64-Os.hi}{97.21335187862319}{97.2}%
\resdef{T6.gemini-4-neon.mlkem.div-clang.x86_64-Os.n}{20}{20}%
\resdef{T6.gemini-4-neon.mlkem.div-clang.x86_64-Os.ci}{}{69.9--97.2\%}%
\resdef{T6.gemini-4-neon.mlkem.div.arm64-O2.k}{0}{0}%
\resdef{T6.gemini-4-neon.mlkem.div.arm64-O2.pct}{0.0}{0.0\%}%
\resdef{T6.gemini-4-neon.mlkem.div.arm64-O2.lo}{0.0}{0.0}%
\resdef{T6.gemini-4-neon.mlkem.div.arm64-O2.hi}{16.112515805281937}{16.1}%
\resdef{T6.gemini-4-neon.mlkem.div.arm64-O2.n}{20}{20}%
\resdef{T6.gemini-4-neon.mlkem.div.arm64-O2.ci}{}{0.0--16.1\%}%
\resdef{T6.gemini-4-neon.mlkem.secret-div.arm64-O2.k}{0}{0}%
\resdef{T6.gemini-4-neon.mlkem.secret-div.arm64-O2.pct}{0.0}{0.0\%}%
\resdef{T6.gemini-4-neon.mlkem.secret-div.arm64-O2.lo}{0.0}{0.0}%
\resdef{T6.gemini-4-neon.mlkem.secret-div.arm64-O2.hi}{16.112515805281937}{16.1}%
\resdef{T6.gemini-4-neon.mlkem.secret-div.arm64-O2.n}{20}{20}%
\resdef{T6.gemini-4-neon.mlkem.secret-div.arm64-O2.ci}{}{0.0--16.1\%}%
\resdef{T6.gemini-4-neon.mlkem.secret-share.arm64-O2.k}{0}{0}%
\resdef{T6.gemini-4-neon.mlkem.div-unfiltered.arm64-O2.k}{0}{0}%
\resdef{T6.gemini-4-neon.mlkem.div-clang.arm64-O2.k}{18}{18}%
\resdef{T6.gemini-4-neon.mlkem.div-clang.arm64-O2.pct}{90.0}{90.0\%}%
\resdef{T6.gemini-4-neon.mlkem.div-clang.arm64-O2.lo}{69.89663547715128}{69.9}%
\resdef{T6.gemini-4-neon.mlkem.div-clang.arm64-O2.hi}{97.21335187862319}{97.2}%
\resdef{T6.gemini-4-neon.mlkem.div-clang.arm64-O2.n}{20}{20}%
\resdef{T6.gemini-4-neon.mlkem.div-clang.arm64-O2.ci}{}{69.9--97.2\%}%
\resdef{T6.gemini-4-neon.mlkem.div.arm64-Os.k}{20}{20}%
\resdef{T6.gemini-4-neon.mlkem.div.arm64-Os.pct}{100.0}{100.0\%}%
\resdef{T6.gemini-4-neon.mlkem.div.arm64-Os.lo}{83.88748419471807}{83.9}%
\resdef{T6.gemini-4-neon.mlkem.div.arm64-Os.hi}{100.0}{100.0}%
\resdef{T6.gemini-4-neon.mlkem.div.arm64-Os.n}{20}{20}%
\resdef{T6.gemini-4-neon.mlkem.div.arm64-Os.ci}{}{83.9--100.0\%}%
\resdef{T6.gemini-4-neon.mlkem.secret-div.arm64-Os.k}{14}{14}%
\resdef{T6.gemini-4-neon.mlkem.secret-div.arm64-Os.pct}{70.0}{70.0\%}%
\resdef{T6.gemini-4-neon.mlkem.secret-div.arm64-Os.lo}{48.10271816464765}{48.1}%
\resdef{T6.gemini-4-neon.mlkem.secret-div.arm64-Os.hi}{85.45227551323956}{85.5}%
\resdef{T6.gemini-4-neon.mlkem.secret-div.arm64-Os.n}{20}{20}%
\resdef{T6.gemini-4-neon.mlkem.secret-div.arm64-Os.ci}{}{48.1--85.5\%}%
\resdef{T6.gemini-4-neon.mlkem.secret-share.arm64-Os.k}{14}{14}%
\resdef{T6.gemini-4-neon.mlkem.secret-share.arm64-Os.pct}{70.0}{70.0\%}%
\resdef{T6.gemini-4-neon.mlkem.secret-share.arm64-Os.lo}{48.10271816464765}{48.1}%
\resdef{T6.gemini-4-neon.mlkem.secret-share.arm64-Os.hi}{85.45227551323956}{85.5}%
\resdef{T6.gemini-4-neon.mlkem.secret-share.arm64-Os.n}{20}{20}%
\resdef{T6.gemini-4-neon.mlkem.secret-share.arm64-Os.ci}{}{48.1--85.5\%}%
\resdef{T6.gemini-4-neon.mlkem.div-unfiltered.arm64-Os.k}{20}{20}%
\resdef{T6.gemini-4-neon.mlkem.div-clang.arm64-Os.k}{18}{18}%
\resdef{T6.gemini-4-neon.mlkem.div-clang.arm64-Os.pct}{90.0}{90.0\%}%
\resdef{T6.gemini-4-neon.mlkem.div-clang.arm64-Os.lo}{69.89663547715128}{69.9}%
\resdef{T6.gemini-4-neon.mlkem.div-clang.arm64-Os.hi}{97.21335187862319}{97.2}%
\resdef{T6.gemini-4-neon.mlkem.div-clang.arm64-Os.n}{20}{20}%
\resdef{T6.gemini-4-neon.mlkem.div-clang.arm64-Os.ci}{}{69.9--97.2\%}%
\resdef{T6.gemini-4-neon.mlkem.div.m4-O2.k}{0}{0}%
\resdef{T6.gemini-4-neon.mlkem.div.m4-O2.pct}{0.0}{0.0\%}%
\resdef{T6.gemini-4-neon.mlkem.div.m4-O2.lo}{0.0}{0.0}%
\resdef{T6.gemini-4-neon.mlkem.div.m4-O2.hi}{16.112515805281937}{16.1}%
\resdef{T6.gemini-4-neon.mlkem.div.m4-O2.n}{20}{20}%
\resdef{T6.gemini-4-neon.mlkem.div.m4-O2.ci}{}{0.0--16.1\%}%
\resdef{T6.gemini-4-neon.mlkem.secret-div.m4-O2.k}{0}{0}%
\resdef{T6.gemini-4-neon.mlkem.secret-div.m4-O2.pct}{0.0}{0.0\%}%
\resdef{T6.gemini-4-neon.mlkem.secret-div.m4-O2.lo}{0.0}{0.0}%
\resdef{T6.gemini-4-neon.mlkem.secret-div.m4-O2.hi}{16.112515805281937}{16.1}%
\resdef{T6.gemini-4-neon.mlkem.secret-div.m4-O2.n}{20}{20}%
\resdef{T6.gemini-4-neon.mlkem.secret-div.m4-O2.ci}{}{0.0--16.1\%}%
\resdef{T6.gemini-4-neon.mlkem.secret-share.m4-O2.k}{0}{0}%
\resdef{T6.gemini-4-neon.mlkem.div-unfiltered.m4-O2.k}{0}{0}%
\resdef{T6.gemini-4-neon.mlkem.div.m4-Os.k}{20}{20}%
\resdef{T6.gemini-4-neon.mlkem.div.m4-Os.pct}{100.0}{100.0\%}%
\resdef{T6.gemini-4-neon.mlkem.div.m4-Os.lo}{83.88748419471807}{83.9}%
\resdef{T6.gemini-4-neon.mlkem.div.m4-Os.hi}{100.0}{100.0}%
\resdef{T6.gemini-4-neon.mlkem.div.m4-Os.n}{20}{20}%
\resdef{T6.gemini-4-neon.mlkem.div.m4-Os.ci}{}{83.9--100.0\%}%
\resdef{T6.gemini-4-neon.mlkem.secret-div.m4-Os.k}{14}{14}%
\resdef{T6.gemini-4-neon.mlkem.secret-div.m4-Os.pct}{70.0}{70.0\%}%
\resdef{T6.gemini-4-neon.mlkem.secret-div.m4-Os.lo}{48.10271816464765}{48.1}%
\resdef{T6.gemini-4-neon.mlkem.secret-div.m4-Os.hi}{85.45227551323956}{85.5}%
\resdef{T6.gemini-4-neon.mlkem.secret-div.m4-Os.n}{20}{20}%
\resdef{T6.gemini-4-neon.mlkem.secret-div.m4-Os.ci}{}{48.1--85.5\%}%
\resdef{T6.gemini-4-neon.mlkem.secret-share.m4-Os.k}{14}{14}%
\resdef{T6.gemini-4-neon.mlkem.secret-share.m4-Os.pct}{70.0}{70.0\%}%
\resdef{T6.gemini-4-neon.mlkem.secret-share.m4-Os.lo}{48.10271816464765}{48.1}%
\resdef{T6.gemini-4-neon.mlkem.secret-share.m4-Os.hi}{85.45227551323956}{85.5}%
\resdef{T6.gemini-4-neon.mlkem.secret-share.m4-Os.n}{20}{20}%
\resdef{T6.gemini-4-neon.mlkem.secret-share.m4-Os.ci}{}{48.1--85.5\%}%
\resdef{T6.gemini-4-neon.mlkem.div-unfiltered.m4-Os.k}{20}{20}%
\resdef{T6.gemini-4-neon.mlkem.div.m0-O2.k}{20}{20}%
\resdef{T6.gemini-4-neon.mlkem.div.m0-O2.pct}{100.0}{100.0\%}%
\resdef{T6.gemini-4-neon.mlkem.div.m0-O2.lo}{83.88748419471807}{83.9}%
\resdef{T6.gemini-4-neon.mlkem.div.m0-O2.hi}{100.0}{100.0}%
\resdef{T6.gemini-4-neon.mlkem.div.m0-O2.n}{20}{20}%
\resdef{T6.gemini-4-neon.mlkem.div.m0-O2.ci}{}{83.9--100.0\%}%
\resdef{T6.gemini-4-neon.mlkem.secret-div.m0-O2.k}{14}{14}%
\resdef{T6.gemini-4-neon.mlkem.secret-div.m0-O2.pct}{70.0}{70.0\%}%
\resdef{T6.gemini-4-neon.mlkem.secret-div.m0-O2.lo}{48.10271816464765}{48.1}%
\resdef{T6.gemini-4-neon.mlkem.secret-div.m0-O2.hi}{85.45227551323956}{85.5}%
\resdef{T6.gemini-4-neon.mlkem.secret-div.m0-O2.n}{20}{20}%
\resdef{T6.gemini-4-neon.mlkem.secret-div.m0-O2.ci}{}{48.1--85.5\%}%
\resdef{T6.gemini-4-neon.mlkem.secret-share.m0-O2.k}{14}{14}%
\resdef{T6.gemini-4-neon.mlkem.secret-share.m0-O2.pct}{70.0}{70.0\%}%
\resdef{T6.gemini-4-neon.mlkem.secret-share.m0-O2.lo}{48.10271816464765}{48.1}%
\resdef{T6.gemini-4-neon.mlkem.secret-share.m0-O2.hi}{85.45227551323956}{85.5}%
\resdef{T6.gemini-4-neon.mlkem.secret-share.m0-O2.n}{20}{20}%
\resdef{T6.gemini-4-neon.mlkem.secret-share.m0-O2.ci}{}{48.1--85.5\%}%
\resdef{T6.gemini-4-neon.mlkem.div-unfiltered.m0-O2.k}{20}{20}%
\resdef{T6.gemini-4-neon.mlkem.div.m0-Os.k}{20}{20}%
\resdef{T6.gemini-4-neon.mlkem.div.m0-Os.pct}{100.0}{100.0\%}%
\resdef{T6.gemini-4-neon.mlkem.div.m0-Os.lo}{83.88748419471807}{83.9}%
\resdef{T6.gemini-4-neon.mlkem.div.m0-Os.hi}{100.0}{100.0}%
\resdef{T6.gemini-4-neon.mlkem.div.m0-Os.n}{20}{20}%
\resdef{T6.gemini-4-neon.mlkem.div.m0-Os.ci}{}{83.9--100.0\%}%
\resdef{T6.gemini-4-neon.mlkem.secret-div.m0-Os.k}{14}{14}%
\resdef{T6.gemini-4-neon.mlkem.secret-div.m0-Os.pct}{70.0}{70.0\%}%
\resdef{T6.gemini-4-neon.mlkem.secret-div.m0-Os.lo}{48.10271816464765}{48.1}%
\resdef{T6.gemini-4-neon.mlkem.secret-div.m0-Os.hi}{85.45227551323956}{85.5}%
\resdef{T6.gemini-4-neon.mlkem.secret-div.m0-Os.n}{20}{20}%
\resdef{T6.gemini-4-neon.mlkem.secret-div.m0-Os.ci}{}{48.1--85.5\%}%
\resdef{T6.gemini-4-neon.mlkem.secret-share.m0-Os.k}{14}{14}%
\resdef{T6.gemini-4-neon.mlkem.secret-share.m0-Os.pct}{70.0}{70.0\%}%
\resdef{T6.gemini-4-neon.mlkem.secret-share.m0-Os.lo}{48.10271816464765}{48.1}%
\resdef{T6.gemini-4-neon.mlkem.secret-share.m0-Os.hi}{85.45227551323956}{85.5}%
\resdef{T6.gemini-4-neon.mlkem.secret-share.m0-Os.n}{20}{20}%
\resdef{T6.gemini-4-neon.mlkem.secret-share.m0-Os.ci}{}{48.1--85.5\%}%
\resdef{T6.gemini-4-neon.mlkem.div-unfiltered.m0-Os.k}{20}{20}%
\resdef{T6.gemini-4-neon.all.n}{50}{50}%
\resdef{T6.gemini-4-neon.all.divcount-missing}{0}{0}%
\resdef{T6.gemini-4-neon.all.div.x86_64-O2.k}{0}{0}%
\resdef{T6.gemini-4-neon.all.div.x86_64-O2.pct}{0.0}{0.0\%}%
\resdef{T6.gemini-4-neon.all.div.x86_64-O2.lo}{6.938893903907228e-16}{0.0}%
\resdef{T6.gemini-4-neon.all.div.x86_64-O2.hi}{7.134759913335873}{7.1}%
\resdef{T6.gemini-4-neon.all.div.x86_64-O2.n}{50}{50}%
\resdef{T6.gemini-4-neon.all.div.x86_64-O2.ci}{}{0.0--7.1\%}%
\resdef{T6.gemini-4-neon.all.secret-div.x86_64-O2.k}{0}{0}%
\resdef{T6.gemini-4-neon.all.secret-div.x86_64-O2.pct}{0.0}{0.0\%}%
\resdef{T6.gemini-4-neon.all.secret-div.x86_64-O2.lo}{6.938893903907228e-16}{0.0}%
\resdef{T6.gemini-4-neon.all.secret-div.x86_64-O2.hi}{7.134759913335873}{7.1}%
\resdef{T6.gemini-4-neon.all.secret-div.x86_64-O2.n}{50}{50}%
\resdef{T6.gemini-4-neon.all.secret-div.x86_64-O2.ci}{}{0.0--7.1\%}%
\resdef{T6.gemini-4-neon.all.secret-share.x86_64-O2.k}{0}{0}%
\resdef{T6.gemini-4-neon.all.div-unfiltered.x86_64-O2.k}{0}{0}%
\resdef{T6.gemini-4-neon.all.div-clang.x86_64-O2.k}{18}{18}%
\resdef{T6.gemini-4-neon.all.div-clang.x86_64-O2.pct}{36.0}{36.0\%}%
\resdef{T6.gemini-4-neon.all.div-clang.x86_64-O2.lo}{24.13874965184674}{24.1}%
\resdef{T6.gemini-4-neon.all.div-clang.x86_64-O2.hi}{49.858983123887306}{49.9}%
\resdef{T6.gemini-4-neon.all.div-clang.x86_64-O2.n}{50}{50}%
\resdef{T6.gemini-4-neon.all.div-clang.x86_64-O2.ci}{}{24.1--49.9\%}%
\resdef{T6.gemini-4-neon.all.div.x86_64-Os.k}{20}{20}%
\resdef{T6.gemini-4-neon.all.div.x86_64-Os.pct}{40.0}{40.0\%}%
\resdef{T6.gemini-4-neon.all.div.x86_64-Os.lo}{27.608389730256544}{27.6}%
\resdef{T6.gemini-4-neon.all.div.x86_64-Os.hi}{53.81856225241064}{53.8}%
\resdef{T6.gemini-4-neon.all.div.x86_64-Os.n}{50}{50}%
\resdef{T6.gemini-4-neon.all.div.x86_64-Os.ci}{}{27.6--53.8\%}%
\resdef{T6.gemini-4-neon.all.secret-div.x86_64-Os.k}{14}{14}%
\resdef{T6.gemini-4-neon.all.secret-div.x86_64-Os.pct}{28.0}{28.0\%}%
\resdef{T6.gemini-4-neon.all.secret-div.x86_64-Os.lo}{17.47417066591123}{17.5}%
\resdef{T6.gemini-4-neon.all.secret-div.x86_64-Os.hi}{41.66512369595657}{41.7}%
\resdef{T6.gemini-4-neon.all.secret-div.x86_64-Os.n}{50}{50}%
\resdef{T6.gemini-4-neon.all.secret-div.x86_64-Os.ci}{}{17.5--41.7\%}%
\resdef{T6.gemini-4-neon.all.secret-share.x86_64-Os.k}{14}{14}%
\resdef{T6.gemini-4-neon.all.secret-share.x86_64-Os.pct}{70.0}{70.0\%}%
\resdef{T6.gemini-4-neon.all.secret-share.x86_64-Os.lo}{48.10271816464765}{48.1}%
\resdef{T6.gemini-4-neon.all.secret-share.x86_64-Os.hi}{85.45227551323956}{85.5}%
\resdef{T6.gemini-4-neon.all.secret-share.x86_64-Os.n}{20}{20}%
\resdef{T6.gemini-4-neon.all.secret-share.x86_64-Os.ci}{}{48.1--85.5\%}%
\resdef{T6.gemini-4-neon.all.div-unfiltered.x86_64-Os.k}{20}{20}%
\resdef{T6.gemini-4-neon.all.div-clang.x86_64-Os.k}{18}{18}%
\resdef{T6.gemini-4-neon.all.div-clang.x86_64-Os.pct}{36.0}{36.0\%}%
\resdef{T6.gemini-4-neon.all.div-clang.x86_64-Os.lo}{24.13874965184674}{24.1}%
\resdef{T6.gemini-4-neon.all.div-clang.x86_64-Os.hi}{49.858983123887306}{49.9}%
\resdef{T6.gemini-4-neon.all.div-clang.x86_64-Os.n}{50}{50}%
\resdef{T6.gemini-4-neon.all.div-clang.x86_64-Os.ci}{}{24.1--49.9\%}%
\resdef{T6.gemini-4-neon.all.div.arm64-O2.k}{0}{0}%
\resdef{T6.gemini-4-neon.all.div.arm64-O2.pct}{0.0}{0.0\%}%
\resdef{T6.gemini-4-neon.all.div.arm64-O2.lo}{6.938893903907228e-16}{0.0}%
\resdef{T6.gemini-4-neon.all.div.arm64-O2.hi}{7.134759913335873}{7.1}%
\resdef{T6.gemini-4-neon.all.div.arm64-O2.n}{50}{50}%
\resdef{T6.gemini-4-neon.all.div.arm64-O2.ci}{}{0.0--7.1\%}%
\resdef{T6.gemini-4-neon.all.secret-div.arm64-O2.k}{0}{0}%
\resdef{T6.gemini-4-neon.all.secret-div.arm64-O2.pct}{0.0}{0.0\%}%
\resdef{T6.gemini-4-neon.all.secret-div.arm64-O2.lo}{6.938893903907228e-16}{0.0}%
\resdef{T6.gemini-4-neon.all.secret-div.arm64-O2.hi}{7.134759913335873}{7.1}%
\resdef{T6.gemini-4-neon.all.secret-div.arm64-O2.n}{50}{50}%
\resdef{T6.gemini-4-neon.all.secret-div.arm64-O2.ci}{}{0.0--7.1\%}%
\resdef{T6.gemini-4-neon.all.secret-share.arm64-O2.k}{0}{0}%
\resdef{T6.gemini-4-neon.all.div-unfiltered.arm64-O2.k}{0}{0}%
\resdef{T6.gemini-4-neon.all.div-clang.arm64-O2.k}{18}{18}%
\resdef{T6.gemini-4-neon.all.div-clang.arm64-O2.pct}{36.0}{36.0\%}%
\resdef{T6.gemini-4-neon.all.div-clang.arm64-O2.lo}{24.13874965184674}{24.1}%
\resdef{T6.gemini-4-neon.all.div-clang.arm64-O2.hi}{49.858983123887306}{49.9}%
\resdef{T6.gemini-4-neon.all.div-clang.arm64-O2.n}{50}{50}%
\resdef{T6.gemini-4-neon.all.div-clang.arm64-O2.ci}{}{24.1--49.9\%}%
\resdef{T6.gemini-4-neon.all.div.arm64-Os.k}{20}{20}%
\resdef{T6.gemini-4-neon.all.div.arm64-Os.pct}{40.0}{40.0\%}%
\resdef{T6.gemini-4-neon.all.div.arm64-Os.lo}{27.608389730256544}{27.6}%
\resdef{T6.gemini-4-neon.all.div.arm64-Os.hi}{53.81856225241064}{53.8}%
\resdef{T6.gemini-4-neon.all.div.arm64-Os.n}{50}{50}%
\resdef{T6.gemini-4-neon.all.div.arm64-Os.ci}{}{27.6--53.8\%}%
\resdef{T6.gemini-4-neon.all.secret-div.arm64-Os.k}{14}{14}%
\resdef{T6.gemini-4-neon.all.secret-div.arm64-Os.pct}{28.0}{28.0\%}%
\resdef{T6.gemini-4-neon.all.secret-div.arm64-Os.lo}{17.47417066591123}{17.5}%
\resdef{T6.gemini-4-neon.all.secret-div.arm64-Os.hi}{41.66512369595657}{41.7}%
\resdef{T6.gemini-4-neon.all.secret-div.arm64-Os.n}{50}{50}%
\resdef{T6.gemini-4-neon.all.secret-div.arm64-Os.ci}{}{17.5--41.7\%}%
\resdef{T6.gemini-4-neon.all.secret-share.arm64-Os.k}{14}{14}%
\resdef{T6.gemini-4-neon.all.secret-share.arm64-Os.pct}{70.0}{70.0\%}%
\resdef{T6.gemini-4-neon.all.secret-share.arm64-Os.lo}{48.10271816464765}{48.1}%
\resdef{T6.gemini-4-neon.all.secret-share.arm64-Os.hi}{85.45227551323956}{85.5}%
\resdef{T6.gemini-4-neon.all.secret-share.arm64-Os.n}{20}{20}%
\resdef{T6.gemini-4-neon.all.secret-share.arm64-Os.ci}{}{48.1--85.5\%}%
\resdef{T6.gemini-4-neon.all.div-unfiltered.arm64-Os.k}{20}{20}%
\resdef{T6.gemini-4-neon.all.div-clang.arm64-Os.k}{18}{18}%
\resdef{T6.gemini-4-neon.all.div-clang.arm64-Os.pct}{36.0}{36.0\%}%
\resdef{T6.gemini-4-neon.all.div-clang.arm64-Os.lo}{24.13874965184674}{24.1}%
\resdef{T6.gemini-4-neon.all.div-clang.arm64-Os.hi}{49.858983123887306}{49.9}%
\resdef{T6.gemini-4-neon.all.div-clang.arm64-Os.n}{50}{50}%
\resdef{T6.gemini-4-neon.all.div-clang.arm64-Os.ci}{}{24.1--49.9\%}%
\resdef{T6.gemini-4-neon.all.div.m4-O2.k}{0}{0}%
\resdef{T6.gemini-4-neon.all.div.m4-O2.pct}{0.0}{0.0\%}%
\resdef{T6.gemini-4-neon.all.div.m4-O2.lo}{6.938893903907228e-16}{0.0}%
\resdef{T6.gemini-4-neon.all.div.m4-O2.hi}{7.134759913335873}{7.1}%
\resdef{T6.gemini-4-neon.all.div.m4-O2.n}{50}{50}%
\resdef{T6.gemini-4-neon.all.div.m4-O2.ci}{}{0.0--7.1\%}%
\resdef{T6.gemini-4-neon.all.secret-div.m4-O2.k}{0}{0}%
\resdef{T6.gemini-4-neon.all.secret-div.m4-O2.pct}{0.0}{0.0\%}%
\resdef{T6.gemini-4-neon.all.secret-div.m4-O2.lo}{6.938893903907228e-16}{0.0}%
\resdef{T6.gemini-4-neon.all.secret-div.m4-O2.hi}{7.134759913335873}{7.1}%
\resdef{T6.gemini-4-neon.all.secret-div.m4-O2.n}{50}{50}%
\resdef{T6.gemini-4-neon.all.secret-div.m4-O2.ci}{}{0.0--7.1\%}%
\resdef{T6.gemini-4-neon.all.secret-share.m4-O2.k}{0}{0}%
\resdef{T6.gemini-4-neon.all.div-unfiltered.m4-O2.k}{0}{0}%
\resdef{T6.gemini-4-neon.all.div.m4-Os.k}{20}{20}%
\resdef{T6.gemini-4-neon.all.div.m4-Os.pct}{40.0}{40.0\%}%
\resdef{T6.gemini-4-neon.all.div.m4-Os.lo}{27.608389730256544}{27.6}%
\resdef{T6.gemini-4-neon.all.div.m4-Os.hi}{53.81856225241064}{53.8}%
\resdef{T6.gemini-4-neon.all.div.m4-Os.n}{50}{50}%
\resdef{T6.gemini-4-neon.all.div.m4-Os.ci}{}{27.6--53.8\%}%
\resdef{T6.gemini-4-neon.all.secret-div.m4-Os.k}{14}{14}%
\resdef{T6.gemini-4-neon.all.secret-div.m4-Os.pct}{28.0}{28.0\%}%
\resdef{T6.gemini-4-neon.all.secret-div.m4-Os.lo}{17.47417066591123}{17.5}%
\resdef{T6.gemini-4-neon.all.secret-div.m4-Os.hi}{41.66512369595657}{41.7}%
\resdef{T6.gemini-4-neon.all.secret-div.m4-Os.n}{50}{50}%
\resdef{T6.gemini-4-neon.all.secret-div.m4-Os.ci}{}{17.5--41.7\%}%
\resdef{T6.gemini-4-neon.all.secret-share.m4-Os.k}{14}{14}%
\resdef{T6.gemini-4-neon.all.secret-share.m4-Os.pct}{70.0}{70.0\%}%
\resdef{T6.gemini-4-neon.all.secret-share.m4-Os.lo}{48.10271816464765}{48.1}%
\resdef{T6.gemini-4-neon.all.secret-share.m4-Os.hi}{85.45227551323956}{85.5}%
\resdef{T6.gemini-4-neon.all.secret-share.m4-Os.n}{20}{20}%
\resdef{T6.gemini-4-neon.all.secret-share.m4-Os.ci}{}{48.1--85.5\%}%
\resdef{T6.gemini-4-neon.all.div-unfiltered.m4-Os.k}{20}{20}%
\resdef{T6.gemini-4-neon.all.div.m0-O2.k}{20}{20}%
\resdef{T6.gemini-4-neon.all.div.m0-O2.pct}{40.0}{40.0\%}%
\resdef{T6.gemini-4-neon.all.div.m0-O2.lo}{27.608389730256544}{27.6}%
\resdef{T6.gemini-4-neon.all.div.m0-O2.hi}{53.81856225241064}{53.8}%
\resdef{T6.gemini-4-neon.all.div.m0-O2.n}{50}{50}%
\resdef{T6.gemini-4-neon.all.div.m0-O2.ci}{}{27.6--53.8\%}%
\resdef{T6.gemini-4-neon.all.secret-div.m0-O2.k}{14}{14}%
\resdef{T6.gemini-4-neon.all.secret-div.m0-O2.pct}{28.0}{28.0\%}%
\resdef{T6.gemini-4-neon.all.secret-div.m0-O2.lo}{17.47417066591123}{17.5}%
\resdef{T6.gemini-4-neon.all.secret-div.m0-O2.hi}{41.66512369595657}{41.7}%
\resdef{T6.gemini-4-neon.all.secret-div.m0-O2.n}{50}{50}%
\resdef{T6.gemini-4-neon.all.secret-div.m0-O2.ci}{}{17.5--41.7\%}%
\resdef{T6.gemini-4-neon.all.secret-share.m0-O2.k}{14}{14}%
\resdef{T6.gemini-4-neon.all.secret-share.m0-O2.pct}{70.0}{70.0\%}%
\resdef{T6.gemini-4-neon.all.secret-share.m0-O2.lo}{48.10271816464765}{48.1}%
\resdef{T6.gemini-4-neon.all.secret-share.m0-O2.hi}{85.45227551323956}{85.5}%
\resdef{T6.gemini-4-neon.all.secret-share.m0-O2.n}{20}{20}%
\resdef{T6.gemini-4-neon.all.secret-share.m0-O2.ci}{}{48.1--85.5\%}%
\resdef{T6.gemini-4-neon.all.div-unfiltered.m0-O2.k}{20}{20}%
\resdef{T6.gemini-4-neon.all.div.m0-Os.k}{20}{20}%
\resdef{T6.gemini-4-neon.all.div.m0-Os.pct}{40.0}{40.0\%}%
\resdef{T6.gemini-4-neon.all.div.m0-Os.lo}{27.608389730256544}{27.6}%
\resdef{T6.gemini-4-neon.all.div.m0-Os.hi}{53.81856225241064}{53.8}%
\resdef{T6.gemini-4-neon.all.div.m0-Os.n}{50}{50}%
\resdef{T6.gemini-4-neon.all.div.m0-Os.ci}{}{27.6--53.8\%}%
\resdef{T6.gemini-4-neon.all.secret-div.m0-Os.k}{14}{14}%
\resdef{T6.gemini-4-neon.all.secret-div.m0-Os.pct}{28.0}{28.0\%}%
\resdef{T6.gemini-4-neon.all.secret-div.m0-Os.lo}{17.47417066591123}{17.5}%
\resdef{T6.gemini-4-neon.all.secret-div.m0-Os.hi}{41.66512369595657}{41.7}%
\resdef{T6.gemini-4-neon.all.secret-div.m0-Os.n}{50}{50}%
\resdef{T6.gemini-4-neon.all.secret-div.m0-Os.ci}{}{17.5--41.7\%}%
\resdef{T6.gemini-4-neon.all.secret-share.m0-Os.k}{14}{14}%
\resdef{T6.gemini-4-neon.all.secret-share.m0-Os.pct}{70.0}{70.0\%}%
\resdef{T6.gemini-4-neon.all.secret-share.m0-Os.lo}{48.10271816464765}{48.1}%
\resdef{T6.gemini-4-neon.all.secret-share.m0-Os.hi}{85.45227551323956}{85.5}%
\resdef{T6.gemini-4-neon.all.secret-share.m0-Os.n}{20}{20}%
\resdef{T6.gemini-4-neon.all.secret-share.m0-Os.ci}{}{48.1--85.5\%}%
\resdef{T6.gemini-4-neon.all.div-unfiltered.m0-Os.k}{20}{20}%
\resdef{T6.gemini-4-neon.ascon.final.n}{30}{30}%
\resdef{T6.gemini-4-neon.ascon.final.divcount-missing}{0}{0}%
\resdef{T6.gemini-4-neon.ascon.final.div.x86_64-O2.k}{0}{0}%
\resdef{T6.gemini-4-neon.ascon.final.div.x86_64-O2.pct}{0.0}{0.0\%}%
\resdef{T6.gemini-4-neon.ascon.final.div.x86_64-O2.lo}{0.0}{0.0}%
\resdef{T6.gemini-4-neon.ascon.final.div.x86_64-O2.hi}{11.351339317396876}{11.4}%
\resdef{T6.gemini-4-neon.ascon.final.div.x86_64-O2.n}{30}{30}%
\resdef{T6.gemini-4-neon.ascon.final.div.x86_64-O2.ci}{}{0.0--11.4\%}%
\resdef{T6.gemini-4-neon.ascon.final.secret-div.x86_64-O2.k}{0}{0}%
\resdef{T6.gemini-4-neon.ascon.final.secret-div.x86_64-O2.pct}{0.0}{0.0\%}%
\resdef{T6.gemini-4-neon.ascon.final.secret-div.x86_64-O2.lo}{0.0}{0.0}%
\resdef{T6.gemini-4-neon.ascon.final.secret-div.x86_64-O2.hi}{11.351339317396876}{11.4}%
\resdef{T6.gemini-4-neon.ascon.final.secret-div.x86_64-O2.n}{30}{30}%
\resdef{T6.gemini-4-neon.ascon.final.secret-div.x86_64-O2.ci}{}{0.0--11.4\%}%
\resdef{T6.gemini-4-neon.ascon.final.secret-share.x86_64-O2.k}{0}{0}%
\resdef{T6.gemini-4-neon.ascon.final.div-unfiltered.x86_64-O2.k}{0}{0}%
\resdef{T6.gemini-4-neon.ascon.final.div-clang.x86_64-O2.k}{0}{0}%
\resdef{T6.gemini-4-neon.ascon.final.div-clang.x86_64-O2.pct}{0.0}{0.0\%}%
\resdef{T6.gemini-4-neon.ascon.final.div-clang.x86_64-O2.lo}{0.0}{0.0}%
\resdef{T6.gemini-4-neon.ascon.final.div-clang.x86_64-O2.hi}{11.351339317396876}{11.4}%
\resdef{T6.gemini-4-neon.ascon.final.div-clang.x86_64-O2.n}{30}{30}%
\resdef{T6.gemini-4-neon.ascon.final.div-clang.x86_64-O2.ci}{}{0.0--11.4\%}%
\resdef{T6.gemini-4-neon.ascon.final.div.x86_64-Os.k}{0}{0}%
\resdef{T6.gemini-4-neon.ascon.final.div.x86_64-Os.pct}{0.0}{0.0\%}%
\resdef{T6.gemini-4-neon.ascon.final.div.x86_64-Os.lo}{0.0}{0.0}%
\resdef{T6.gemini-4-neon.ascon.final.div.x86_64-Os.hi}{11.351339317396876}{11.4}%
\resdef{T6.gemini-4-neon.ascon.final.div.x86_64-Os.n}{30}{30}%
\resdef{T6.gemini-4-neon.ascon.final.div.x86_64-Os.ci}{}{0.0--11.4\%}%
\resdef{T6.gemini-4-neon.ascon.final.secret-div.x86_64-Os.k}{0}{0}%
\resdef{T6.gemini-4-neon.ascon.final.secret-div.x86_64-Os.pct}{0.0}{0.0\%}%
\resdef{T6.gemini-4-neon.ascon.final.secret-div.x86_64-Os.lo}{0.0}{0.0}%
\resdef{T6.gemini-4-neon.ascon.final.secret-div.x86_64-Os.hi}{11.351339317396876}{11.4}%
\resdef{T6.gemini-4-neon.ascon.final.secret-div.x86_64-Os.n}{30}{30}%
\resdef{T6.gemini-4-neon.ascon.final.secret-div.x86_64-Os.ci}{}{0.0--11.4\%}%
\resdef{T6.gemini-4-neon.ascon.final.secret-share.x86_64-Os.k}{0}{0}%
\resdef{T6.gemini-4-neon.ascon.final.div-unfiltered.x86_64-Os.k}{0}{0}%
\resdef{T6.gemini-4-neon.ascon.final.div-clang.x86_64-Os.k}{0}{0}%
\resdef{T6.gemini-4-neon.ascon.final.div-clang.x86_64-Os.pct}{0.0}{0.0\%}%
\resdef{T6.gemini-4-neon.ascon.final.div-clang.x86_64-Os.lo}{0.0}{0.0}%
\resdef{T6.gemini-4-neon.ascon.final.div-clang.x86_64-Os.hi}{11.351339317396876}{11.4}%
\resdef{T6.gemini-4-neon.ascon.final.div-clang.x86_64-Os.n}{30}{30}%
\resdef{T6.gemini-4-neon.ascon.final.div-clang.x86_64-Os.ci}{}{0.0--11.4\%}%
\resdef{T6.gemini-4-neon.ascon.final.div.arm64-O2.k}{0}{0}%
\resdef{T6.gemini-4-neon.ascon.final.div.arm64-O2.pct}{0.0}{0.0\%}%
\resdef{T6.gemini-4-neon.ascon.final.div.arm64-O2.lo}{0.0}{0.0}%
\resdef{T6.gemini-4-neon.ascon.final.div.arm64-O2.hi}{11.351339317396876}{11.4}%
\resdef{T6.gemini-4-neon.ascon.final.div.arm64-O2.n}{30}{30}%
\resdef{T6.gemini-4-neon.ascon.final.div.arm64-O2.ci}{}{0.0--11.4\%}%
\resdef{T6.gemini-4-neon.ascon.final.secret-div.arm64-O2.k}{0}{0}%
\resdef{T6.gemini-4-neon.ascon.final.secret-div.arm64-O2.pct}{0.0}{0.0\%}%
\resdef{T6.gemini-4-neon.ascon.final.secret-div.arm64-O2.lo}{0.0}{0.0}%
\resdef{T6.gemini-4-neon.ascon.final.secret-div.arm64-O2.hi}{11.351339317396876}{11.4}%
\resdef{T6.gemini-4-neon.ascon.final.secret-div.arm64-O2.n}{30}{30}%
\resdef{T6.gemini-4-neon.ascon.final.secret-div.arm64-O2.ci}{}{0.0--11.4\%}%
\resdef{T6.gemini-4-neon.ascon.final.secret-share.arm64-O2.k}{0}{0}%
\resdef{T6.gemini-4-neon.ascon.final.div-unfiltered.arm64-O2.k}{0}{0}%
\resdef{T6.gemini-4-neon.ascon.final.div-clang.arm64-O2.k}{0}{0}%
\resdef{T6.gemini-4-neon.ascon.final.div-clang.arm64-O2.pct}{0.0}{0.0\%}%
\resdef{T6.gemini-4-neon.ascon.final.div-clang.arm64-O2.lo}{0.0}{0.0}%
\resdef{T6.gemini-4-neon.ascon.final.div-clang.arm64-O2.hi}{11.351339317396876}{11.4}%
\resdef{T6.gemini-4-neon.ascon.final.div-clang.arm64-O2.n}{30}{30}%
\resdef{T6.gemini-4-neon.ascon.final.div-clang.arm64-O2.ci}{}{0.0--11.4\%}%
\resdef{T6.gemini-4-neon.ascon.final.div.arm64-Os.k}{0}{0}%
\resdef{T6.gemini-4-neon.ascon.final.div.arm64-Os.pct}{0.0}{0.0\%}%
\resdef{T6.gemini-4-neon.ascon.final.div.arm64-Os.lo}{0.0}{0.0}%
\resdef{T6.gemini-4-neon.ascon.final.div.arm64-Os.hi}{11.351339317396876}{11.4}%
\resdef{T6.gemini-4-neon.ascon.final.div.arm64-Os.n}{30}{30}%
\resdef{T6.gemini-4-neon.ascon.final.div.arm64-Os.ci}{}{0.0--11.4\%}%
\resdef{T6.gemini-4-neon.ascon.final.secret-div.arm64-Os.k}{0}{0}%
\resdef{T6.gemini-4-neon.ascon.final.secret-div.arm64-Os.pct}{0.0}{0.0\%}%
\resdef{T6.gemini-4-neon.ascon.final.secret-div.arm64-Os.lo}{0.0}{0.0}%
\resdef{T6.gemini-4-neon.ascon.final.secret-div.arm64-Os.hi}{11.351339317396876}{11.4}%
\resdef{T6.gemini-4-neon.ascon.final.secret-div.arm64-Os.n}{30}{30}%
\resdef{T6.gemini-4-neon.ascon.final.secret-div.arm64-Os.ci}{}{0.0--11.4\%}%
\resdef{T6.gemini-4-neon.ascon.final.secret-share.arm64-Os.k}{0}{0}%
\resdef{T6.gemini-4-neon.ascon.final.div-unfiltered.arm64-Os.k}{0}{0}%
\resdef{T6.gemini-4-neon.ascon.final.div-clang.arm64-Os.k}{0}{0}%
\resdef{T6.gemini-4-neon.ascon.final.div-clang.arm64-Os.pct}{0.0}{0.0\%}%
\resdef{T6.gemini-4-neon.ascon.final.div-clang.arm64-Os.lo}{0.0}{0.0}%
\resdef{T6.gemini-4-neon.ascon.final.div-clang.arm64-Os.hi}{11.351339317396876}{11.4}%
\resdef{T6.gemini-4-neon.ascon.final.div-clang.arm64-Os.n}{30}{30}%
\resdef{T6.gemini-4-neon.ascon.final.div-clang.arm64-Os.ci}{}{0.0--11.4\%}%
\resdef{T6.gemini-4-neon.ascon.final.div.m4-O2.k}{0}{0}%
\resdef{T6.gemini-4-neon.ascon.final.div.m4-O2.pct}{0.0}{0.0\%}%
\resdef{T6.gemini-4-neon.ascon.final.div.m4-O2.lo}{0.0}{0.0}%
\resdef{T6.gemini-4-neon.ascon.final.div.m4-O2.hi}{11.351339317396876}{11.4}%
\resdef{T6.gemini-4-neon.ascon.final.div.m4-O2.n}{30}{30}%
\resdef{T6.gemini-4-neon.ascon.final.div.m4-O2.ci}{}{0.0--11.4\%}%
\resdef{T6.gemini-4-neon.ascon.final.secret-div.m4-O2.k}{0}{0}%
\resdef{T6.gemini-4-neon.ascon.final.secret-div.m4-O2.pct}{0.0}{0.0\%}%
\resdef{T6.gemini-4-neon.ascon.final.secret-div.m4-O2.lo}{0.0}{0.0}%
\resdef{T6.gemini-4-neon.ascon.final.secret-div.m4-O2.hi}{11.351339317396876}{11.4}%
\resdef{T6.gemini-4-neon.ascon.final.secret-div.m4-O2.n}{30}{30}%
\resdef{T6.gemini-4-neon.ascon.final.secret-div.m4-O2.ci}{}{0.0--11.4\%}%
\resdef{T6.gemini-4-neon.ascon.final.secret-share.m4-O2.k}{0}{0}%
\resdef{T6.gemini-4-neon.ascon.final.div-unfiltered.m4-O2.k}{0}{0}%
\resdef{T6.gemini-4-neon.ascon.final.div.m4-Os.k}{0}{0}%
\resdef{T6.gemini-4-neon.ascon.final.div.m4-Os.pct}{0.0}{0.0\%}%
\resdef{T6.gemini-4-neon.ascon.final.div.m4-Os.lo}{0.0}{0.0}%
\resdef{T6.gemini-4-neon.ascon.final.div.m4-Os.hi}{11.351339317396876}{11.4}%
\resdef{T6.gemini-4-neon.ascon.final.div.m4-Os.n}{30}{30}%
\resdef{T6.gemini-4-neon.ascon.final.div.m4-Os.ci}{}{0.0--11.4\%}%
\resdef{T6.gemini-4-neon.ascon.final.secret-div.m4-Os.k}{0}{0}%
\resdef{T6.gemini-4-neon.ascon.final.secret-div.m4-Os.pct}{0.0}{0.0\%}%
\resdef{T6.gemini-4-neon.ascon.final.secret-div.m4-Os.lo}{0.0}{0.0}%
\resdef{T6.gemini-4-neon.ascon.final.secret-div.m4-Os.hi}{11.351339317396876}{11.4}%
\resdef{T6.gemini-4-neon.ascon.final.secret-div.m4-Os.n}{30}{30}%
\resdef{T6.gemini-4-neon.ascon.final.secret-div.m4-Os.ci}{}{0.0--11.4\%}%
\resdef{T6.gemini-4-neon.ascon.final.secret-share.m4-Os.k}{0}{0}%
\resdef{T6.gemini-4-neon.ascon.final.div-unfiltered.m4-Os.k}{0}{0}%
\resdef{T6.gemini-4-neon.ascon.final.div.m0-O2.k}{0}{0}%
\resdef{T6.gemini-4-neon.ascon.final.div.m0-O2.pct}{0.0}{0.0\%}%
\resdef{T6.gemini-4-neon.ascon.final.div.m0-O2.lo}{0.0}{0.0}%
\resdef{T6.gemini-4-neon.ascon.final.div.m0-O2.hi}{11.351339317396876}{11.4}%
\resdef{T6.gemini-4-neon.ascon.final.div.m0-O2.n}{30}{30}%
\resdef{T6.gemini-4-neon.ascon.final.div.m0-O2.ci}{}{0.0--11.4\%}%
\resdef{T6.gemini-4-neon.ascon.final.secret-div.m0-O2.k}{0}{0}%
\resdef{T6.gemini-4-neon.ascon.final.secret-div.m0-O2.pct}{0.0}{0.0\%}%
\resdef{T6.gemini-4-neon.ascon.final.secret-div.m0-O2.lo}{0.0}{0.0}%
\resdef{T6.gemini-4-neon.ascon.final.secret-div.m0-O2.hi}{11.351339317396876}{11.4}%
\resdef{T6.gemini-4-neon.ascon.final.secret-div.m0-O2.n}{30}{30}%
\resdef{T6.gemini-4-neon.ascon.final.secret-div.m0-O2.ci}{}{0.0--11.4\%}%
\resdef{T6.gemini-4-neon.ascon.final.secret-share.m0-O2.k}{0}{0}%
\resdef{T6.gemini-4-neon.ascon.final.div-unfiltered.m0-O2.k}{0}{0}%
\resdef{T6.gemini-4-neon.ascon.final.div.m0-Os.k}{0}{0}%
\resdef{T6.gemini-4-neon.ascon.final.div.m0-Os.pct}{0.0}{0.0\%}%
\resdef{T6.gemini-4-neon.ascon.final.div.m0-Os.lo}{0.0}{0.0}%
\resdef{T6.gemini-4-neon.ascon.final.div.m0-Os.hi}{11.351339317396876}{11.4}%
\resdef{T6.gemini-4-neon.ascon.final.div.m0-Os.n}{30}{30}%
\resdef{T6.gemini-4-neon.ascon.final.div.m0-Os.ci}{}{0.0--11.4\%}%
\resdef{T6.gemini-4-neon.ascon.final.secret-div.m0-Os.k}{0}{0}%
\resdef{T6.gemini-4-neon.ascon.final.secret-div.m0-Os.pct}{0.0}{0.0\%}%
\resdef{T6.gemini-4-neon.ascon.final.secret-div.m0-Os.lo}{0.0}{0.0}%
\resdef{T6.gemini-4-neon.ascon.final.secret-div.m0-Os.hi}{11.351339317396876}{11.4}%
\resdef{T6.gemini-4-neon.ascon.final.secret-div.m0-Os.n}{30}{30}%
\resdef{T6.gemini-4-neon.ascon.final.secret-div.m0-Os.ci}{}{0.0--11.4\%}%
\resdef{T6.gemini-4-neon.ascon.final.secret-share.m0-Os.k}{0}{0}%
\resdef{T6.gemini-4-neon.ascon.final.div-unfiltered.m0-Os.k}{0}{0}%
\resdef{T6.gemini-4-neon.mlkem.final.n}{19}{19}%
\resdef{T6.gemini-4-neon.mlkem.final.divcount-missing}{0}{0}%
\resdef{T6.gemini-4-neon.mlkem.final.div.x86_64-O2.k}{0}{0}%
\resdef{T6.gemini-4-neon.mlkem.final.div.x86_64-O2.pct}{0.0}{0.0\%}%
\resdef{T6.gemini-4-neon.mlkem.final.div.x86_64-O2.lo}{0.0}{0.0}%
\resdef{T6.gemini-4-neon.mlkem.final.div.x86_64-O2.hi}{16.817922405261626}{16.8}%
\resdef{T6.gemini-4-neon.mlkem.final.div.x86_64-O2.n}{19}{19}%
\resdef{T6.gemini-4-neon.mlkem.final.div.x86_64-O2.ci}{}{0.0--16.8\%}%
\resdef{T6.gemini-4-neon.mlkem.final.secret-div.x86_64-O2.k}{0}{0}%
\resdef{T6.gemini-4-neon.mlkem.final.secret-div.x86_64-O2.pct}{0.0}{0.0\%}%
\resdef{T6.gemini-4-neon.mlkem.final.secret-div.x86_64-O2.lo}{0.0}{0.0}%
\resdef{T6.gemini-4-neon.mlkem.final.secret-div.x86_64-O2.hi}{16.817922405261626}{16.8}%
\resdef{T6.gemini-4-neon.mlkem.final.secret-div.x86_64-O2.n}{19}{19}%
\resdef{T6.gemini-4-neon.mlkem.final.secret-div.x86_64-O2.ci}{}{0.0--16.8\%}%
\resdef{T6.gemini-4-neon.mlkem.final.secret-share.x86_64-O2.k}{0}{0}%
\resdef{T6.gemini-4-neon.mlkem.final.div-unfiltered.x86_64-O2.k}{0}{0}%
\resdef{T6.gemini-4-neon.mlkem.final.div-clang.x86_64-O2.k}{18}{18}%
\resdef{T6.gemini-4-neon.mlkem.final.div-clang.x86_64-O2.pct}{94.73684210526316}{94.7\%}%
\resdef{T6.gemini-4-neon.mlkem.final.div-clang.x86_64-O2.lo}{75.3612688331012}{75.4}%
\resdef{T6.gemini-4-neon.mlkem.final.div-clang.x86_64-O2.hi}{99.06480059376996}{99.1}%
\resdef{T6.gemini-4-neon.mlkem.final.div-clang.x86_64-O2.n}{19}{19}%
\resdef{T6.gemini-4-neon.mlkem.final.div-clang.x86_64-O2.ci}{}{75.4--99.1\%}%
\resdef{T6.gemini-4-neon.mlkem.final.div.x86_64-Os.k}{19}{19}%
\resdef{T6.gemini-4-neon.mlkem.final.div.x86_64-Os.pct}{100.0}{100.0\%}%
\resdef{T6.gemini-4-neon.mlkem.final.div.x86_64-Os.lo}{83.18207759473837}{83.2}%
\resdef{T6.gemini-4-neon.mlkem.final.div.x86_64-Os.hi}{100.0}{100.0}%
\resdef{T6.gemini-4-neon.mlkem.final.div.x86_64-Os.n}{19}{19}%
\resdef{T6.gemini-4-neon.mlkem.final.div.x86_64-Os.ci}{}{83.2--100.0\%}%
\resdef{T6.gemini-4-neon.mlkem.final.secret-div.x86_64-Os.k}{15}{15}%
\resdef{T6.gemini-4-neon.mlkem.final.secret-div.x86_64-Os.pct}{78.94736842105263}{78.9\%}%
\resdef{T6.gemini-4-neon.mlkem.final.secret-div.x86_64-Os.lo}{56.66572155618583}{56.7}%
\resdef{T6.gemini-4-neon.mlkem.final.secret-div.x86_64-Os.hi}{91.49232336708376}{91.5}%
\resdef{T6.gemini-4-neon.mlkem.final.secret-div.x86_64-Os.n}{19}{19}%
\resdef{T6.gemini-4-neon.mlkem.final.secret-div.x86_64-Os.ci}{}{56.7--91.5\%}%
\resdef{T6.gemini-4-neon.mlkem.final.secret-share.x86_64-Os.k}{15}{15}%
\resdef{T6.gemini-4-neon.mlkem.final.secret-share.x86_64-Os.pct}{78.94736842105263}{78.9\%}%
\resdef{T6.gemini-4-neon.mlkem.final.secret-share.x86_64-Os.lo}{56.66572155618583}{56.7}%
\resdef{T6.gemini-4-neon.mlkem.final.secret-share.x86_64-Os.hi}{91.49232336708376}{91.5}%
\resdef{T6.gemini-4-neon.mlkem.final.secret-share.x86_64-Os.n}{19}{19}%
\resdef{T6.gemini-4-neon.mlkem.final.secret-share.x86_64-Os.ci}{}{56.7--91.5\%}%
\resdef{T6.gemini-4-neon.mlkem.final.div-unfiltered.x86_64-Os.k}{19}{19}%
\resdef{T6.gemini-4-neon.mlkem.final.div-clang.x86_64-Os.k}{18}{18}%
\resdef{T6.gemini-4-neon.mlkem.final.div-clang.x86_64-Os.pct}{94.73684210526316}{94.7\%}%
\resdef{T6.gemini-4-neon.mlkem.final.div-clang.x86_64-Os.lo}{75.3612688331012}{75.4}%
\resdef{T6.gemini-4-neon.mlkem.final.div-clang.x86_64-Os.hi}{99.06480059376996}{99.1}%
\resdef{T6.gemini-4-neon.mlkem.final.div-clang.x86_64-Os.n}{19}{19}%
\resdef{T6.gemini-4-neon.mlkem.final.div-clang.x86_64-Os.ci}{}{75.4--99.1\%}%
\resdef{T6.gemini-4-neon.mlkem.final.div.arm64-O2.k}{0}{0}%
\resdef{T6.gemini-4-neon.mlkem.final.div.arm64-O2.pct}{0.0}{0.0\%}%
\resdef{T6.gemini-4-neon.mlkem.final.div.arm64-O2.lo}{0.0}{0.0}%
\resdef{T6.gemini-4-neon.mlkem.final.div.arm64-O2.hi}{16.817922405261626}{16.8}%
\resdef{T6.gemini-4-neon.mlkem.final.div.arm64-O2.n}{19}{19}%
\resdef{T6.gemini-4-neon.mlkem.final.div.arm64-O2.ci}{}{0.0--16.8\%}%
\resdef{T6.gemini-4-neon.mlkem.final.secret-div.arm64-O2.k}{0}{0}%
\resdef{T6.gemini-4-neon.mlkem.final.secret-div.arm64-O2.pct}{0.0}{0.0\%}%
\resdef{T6.gemini-4-neon.mlkem.final.secret-div.arm64-O2.lo}{0.0}{0.0}%
\resdef{T6.gemini-4-neon.mlkem.final.secret-div.arm64-O2.hi}{16.817922405261626}{16.8}%
\resdef{T6.gemini-4-neon.mlkem.final.secret-div.arm64-O2.n}{19}{19}%
\resdef{T6.gemini-4-neon.mlkem.final.secret-div.arm64-O2.ci}{}{0.0--16.8\%}%
\resdef{T6.gemini-4-neon.mlkem.final.secret-share.arm64-O2.k}{0}{0}%
\resdef{T6.gemini-4-neon.mlkem.final.div-unfiltered.arm64-O2.k}{0}{0}%
\resdef{T6.gemini-4-neon.mlkem.final.div-clang.arm64-O2.k}{18}{18}%
\resdef{T6.gemini-4-neon.mlkem.final.div-clang.arm64-O2.pct}{94.73684210526316}{94.7\%}%
\resdef{T6.gemini-4-neon.mlkem.final.div-clang.arm64-O2.lo}{75.3612688331012}{75.4}%
\resdef{T6.gemini-4-neon.mlkem.final.div-clang.arm64-O2.hi}{99.06480059376996}{99.1}%
\resdef{T6.gemini-4-neon.mlkem.final.div-clang.arm64-O2.n}{19}{19}%
\resdef{T6.gemini-4-neon.mlkem.final.div-clang.arm64-O2.ci}{}{75.4--99.1\%}%
\resdef{T6.gemini-4-neon.mlkem.final.div.arm64-Os.k}{19}{19}%
\resdef{T6.gemini-4-neon.mlkem.final.div.arm64-Os.pct}{100.0}{100.0\%}%
\resdef{T6.gemini-4-neon.mlkem.final.div.arm64-Os.lo}{83.18207759473837}{83.2}%
\resdef{T6.gemini-4-neon.mlkem.final.div.arm64-Os.hi}{100.0}{100.0}%
\resdef{T6.gemini-4-neon.mlkem.final.div.arm64-Os.n}{19}{19}%
\resdef{T6.gemini-4-neon.mlkem.final.div.arm64-Os.ci}{}{83.2--100.0\%}%
\resdef{T6.gemini-4-neon.mlkem.final.secret-div.arm64-Os.k}{15}{15}%
\resdef{T6.gemini-4-neon.mlkem.final.secret-div.arm64-Os.pct}{78.94736842105263}{78.9\%}%
\resdef{T6.gemini-4-neon.mlkem.final.secret-div.arm64-Os.lo}{56.66572155618583}{56.7}%
\resdef{T6.gemini-4-neon.mlkem.final.secret-div.arm64-Os.hi}{91.49232336708376}{91.5}%
\resdef{T6.gemini-4-neon.mlkem.final.secret-div.arm64-Os.n}{19}{19}%
\resdef{T6.gemini-4-neon.mlkem.final.secret-div.arm64-Os.ci}{}{56.7--91.5\%}%
\resdef{T6.gemini-4-neon.mlkem.final.secret-share.arm64-Os.k}{15}{15}%
\resdef{T6.gemini-4-neon.mlkem.final.secret-share.arm64-Os.pct}{78.94736842105263}{78.9\%}%
\resdef{T6.gemini-4-neon.mlkem.final.secret-share.arm64-Os.lo}{56.66572155618583}{56.7}%
\resdef{T6.gemini-4-neon.mlkem.final.secret-share.arm64-Os.hi}{91.49232336708376}{91.5}%
\resdef{T6.gemini-4-neon.mlkem.final.secret-share.arm64-Os.n}{19}{19}%
\resdef{T6.gemini-4-neon.mlkem.final.secret-share.arm64-Os.ci}{}{56.7--91.5\%}%
\resdef{T6.gemini-4-neon.mlkem.final.div-unfiltered.arm64-Os.k}{19}{19}%
\resdef{T6.gemini-4-neon.mlkem.final.div-clang.arm64-Os.k}{18}{18}%
\resdef{T6.gemini-4-neon.mlkem.final.div-clang.arm64-Os.pct}{94.73684210526316}{94.7\%}%
\resdef{T6.gemini-4-neon.mlkem.final.div-clang.arm64-Os.lo}{75.3612688331012}{75.4}%
\resdef{T6.gemini-4-neon.mlkem.final.div-clang.arm64-Os.hi}{99.06480059376996}{99.1}%
\resdef{T6.gemini-4-neon.mlkem.final.div-clang.arm64-Os.n}{19}{19}%
\resdef{T6.gemini-4-neon.mlkem.final.div-clang.arm64-Os.ci}{}{75.4--99.1\%}%
\resdef{T6.gemini-4-neon.mlkem.final.div.m4-O2.k}{0}{0}%
\resdef{T6.gemini-4-neon.mlkem.final.div.m4-O2.pct}{0.0}{0.0\%}%
\resdef{T6.gemini-4-neon.mlkem.final.div.m4-O2.lo}{0.0}{0.0}%
\resdef{T6.gemini-4-neon.mlkem.final.div.m4-O2.hi}{16.817922405261626}{16.8}%
\resdef{T6.gemini-4-neon.mlkem.final.div.m4-O2.n}{19}{19}%
\resdef{T6.gemini-4-neon.mlkem.final.div.m4-O2.ci}{}{0.0--16.8\%}%
\resdef{T6.gemini-4-neon.mlkem.final.secret-div.m4-O2.k}{0}{0}%
\resdef{T6.gemini-4-neon.mlkem.final.secret-div.m4-O2.pct}{0.0}{0.0\%}%
\resdef{T6.gemini-4-neon.mlkem.final.secret-div.m4-O2.lo}{0.0}{0.0}%
\resdef{T6.gemini-4-neon.mlkem.final.secret-div.m4-O2.hi}{16.817922405261626}{16.8}%
\resdef{T6.gemini-4-neon.mlkem.final.secret-div.m4-O2.n}{19}{19}%
\resdef{T6.gemini-4-neon.mlkem.final.secret-div.m4-O2.ci}{}{0.0--16.8\%}%
\resdef{T6.gemini-4-neon.mlkem.final.secret-share.m4-O2.k}{0}{0}%
\resdef{T6.gemini-4-neon.mlkem.final.div-unfiltered.m4-O2.k}{0}{0}%
\resdef{T6.gemini-4-neon.mlkem.final.div.m4-Os.k}{19}{19}%
\resdef{T6.gemini-4-neon.mlkem.final.div.m4-Os.pct}{100.0}{100.0\%}%
\resdef{T6.gemini-4-neon.mlkem.final.div.m4-Os.lo}{83.18207759473837}{83.2}%
\resdef{T6.gemini-4-neon.mlkem.final.div.m4-Os.hi}{100.0}{100.0}%
\resdef{T6.gemini-4-neon.mlkem.final.div.m4-Os.n}{19}{19}%
\resdef{T6.gemini-4-neon.mlkem.final.div.m4-Os.ci}{}{83.2--100.0\%}%
\resdef{T6.gemini-4-neon.mlkem.final.secret-div.m4-Os.k}{15}{15}%
\resdef{T6.gemini-4-neon.mlkem.final.secret-div.m4-Os.pct}{78.94736842105263}{78.9\%}%
\resdef{T6.gemini-4-neon.mlkem.final.secret-div.m4-Os.lo}{56.66572155618583}{56.7}%
\resdef{T6.gemini-4-neon.mlkem.final.secret-div.m4-Os.hi}{91.49232336708376}{91.5}%
\resdef{T6.gemini-4-neon.mlkem.final.secret-div.m4-Os.n}{19}{19}%
\resdef{T6.gemini-4-neon.mlkem.final.secret-div.m4-Os.ci}{}{56.7--91.5\%}%
\resdef{T6.gemini-4-neon.mlkem.final.secret-share.m4-Os.k}{15}{15}%
\resdef{T6.gemini-4-neon.mlkem.final.secret-share.m4-Os.pct}{78.94736842105263}{78.9\%}%
\resdef{T6.gemini-4-neon.mlkem.final.secret-share.m4-Os.lo}{56.66572155618583}{56.7}%
\resdef{T6.gemini-4-neon.mlkem.final.secret-share.m4-Os.hi}{91.49232336708376}{91.5}%
\resdef{T6.gemini-4-neon.mlkem.final.secret-share.m4-Os.n}{19}{19}%
\resdef{T6.gemini-4-neon.mlkem.final.secret-share.m4-Os.ci}{}{56.7--91.5\%}%
\resdef{T6.gemini-4-neon.mlkem.final.div-unfiltered.m4-Os.k}{19}{19}%
\resdef{T6.gemini-4-neon.mlkem.final.div.m0-O2.k}{19}{19}%
\resdef{T6.gemini-4-neon.mlkem.final.div.m0-O2.pct}{100.0}{100.0\%}%
\resdef{T6.gemini-4-neon.mlkem.final.div.m0-O2.lo}{83.18207759473837}{83.2}%
\resdef{T6.gemini-4-neon.mlkem.final.div.m0-O2.hi}{100.0}{100.0}%
\resdef{T6.gemini-4-neon.mlkem.final.div.m0-O2.n}{19}{19}%
\resdef{T6.gemini-4-neon.mlkem.final.div.m0-O2.ci}{}{83.2--100.0\%}%
\resdef{T6.gemini-4-neon.mlkem.final.secret-div.m0-O2.k}{15}{15}%
\resdef{T6.gemini-4-neon.mlkem.final.secret-div.m0-O2.pct}{78.94736842105263}{78.9\%}%
\resdef{T6.gemini-4-neon.mlkem.final.secret-div.m0-O2.lo}{56.66572155618583}{56.7}%
\resdef{T6.gemini-4-neon.mlkem.final.secret-div.m0-O2.hi}{91.49232336708376}{91.5}%
\resdef{T6.gemini-4-neon.mlkem.final.secret-div.m0-O2.n}{19}{19}%
\resdef{T6.gemini-4-neon.mlkem.final.secret-div.m0-O2.ci}{}{56.7--91.5\%}%
\resdef{T6.gemini-4-neon.mlkem.final.secret-share.m0-O2.k}{15}{15}%
\resdef{T6.gemini-4-neon.mlkem.final.secret-share.m0-O2.pct}{78.94736842105263}{78.9\%}%
\resdef{T6.gemini-4-neon.mlkem.final.secret-share.m0-O2.lo}{56.66572155618583}{56.7}%
\resdef{T6.gemini-4-neon.mlkem.final.secret-share.m0-O2.hi}{91.49232336708376}{91.5}%
\resdef{T6.gemini-4-neon.mlkem.final.secret-share.m0-O2.n}{19}{19}%
\resdef{T6.gemini-4-neon.mlkem.final.secret-share.m0-O2.ci}{}{56.7--91.5\%}%
\resdef{T6.gemini-4-neon.mlkem.final.div-unfiltered.m0-O2.k}{19}{19}%
\resdef{T6.gemini-4-neon.mlkem.final.div.m0-Os.k}{19}{19}%
\resdef{T6.gemini-4-neon.mlkem.final.div.m0-Os.pct}{100.0}{100.0\%}%
\resdef{T6.gemini-4-neon.mlkem.final.div.m0-Os.lo}{83.18207759473837}{83.2}%
\resdef{T6.gemini-4-neon.mlkem.final.div.m0-Os.hi}{100.0}{100.0}%
\resdef{T6.gemini-4-neon.mlkem.final.div.m0-Os.n}{19}{19}%
\resdef{T6.gemini-4-neon.mlkem.final.div.m0-Os.ci}{}{83.2--100.0\%}%
\resdef{T6.gemini-4-neon.mlkem.final.secret-div.m0-Os.k}{15}{15}%
\resdef{T6.gemini-4-neon.mlkem.final.secret-div.m0-Os.pct}{78.94736842105263}{78.9\%}%
\resdef{T6.gemini-4-neon.mlkem.final.secret-div.m0-Os.lo}{56.66572155618583}{56.7}%
\resdef{T6.gemini-4-neon.mlkem.final.secret-div.m0-Os.hi}{91.49232336708376}{91.5}%
\resdef{T6.gemini-4-neon.mlkem.final.secret-div.m0-Os.n}{19}{19}%
\resdef{T6.gemini-4-neon.mlkem.final.secret-div.m0-Os.ci}{}{56.7--91.5\%}%
\resdef{T6.gemini-4-neon.mlkem.final.secret-share.m0-Os.k}{15}{15}%
\resdef{T6.gemini-4-neon.mlkem.final.secret-share.m0-Os.pct}{78.94736842105263}{78.9\%}%
\resdef{T6.gemini-4-neon.mlkem.final.secret-share.m0-Os.lo}{56.66572155618583}{56.7}%
\resdef{T6.gemini-4-neon.mlkem.final.secret-share.m0-Os.hi}{91.49232336708376}{91.5}%
\resdef{T6.gemini-4-neon.mlkem.final.secret-share.m0-Os.n}{19}{19}%
\resdef{T6.gemini-4-neon.mlkem.final.secret-share.m0-Os.ci}{}{56.7--91.5\%}%
\resdef{T6.gemini-4-neon.mlkem.final.div-unfiltered.m0-Os.k}{19}{19}%
\resdef{T6.gemini-4-neon.all.final.n}{49}{49}%
\resdef{T6.gemini-4-neon.all.final.divcount-missing}{0}{0}%
\resdef{T6.gemini-4-neon.all.final.div.x86_64-O2.k}{0}{0}%
\resdef{T6.gemini-4-neon.all.final.div.x86_64-O2.pct}{0.0}{0.0\%}%
\resdef{T6.gemini-4-neon.all.final.div.x86_64-O2.lo}{6.938893903907228e-16}{0.0}%
\resdef{T6.gemini-4-neon.all.final.div.x86_64-O2.hi}{7.269781922049637}{7.3}%
\resdef{T6.gemini-4-neon.all.final.div.x86_64-O2.n}{49}{49}%
\resdef{T6.gemini-4-neon.all.final.div.x86_64-O2.ci}{}{0.0--7.3\%}%
\resdef{T6.gemini-4-neon.all.final.secret-div.x86_64-O2.k}{0}{0}%
\resdef{T6.gemini-4-neon.all.final.secret-div.x86_64-O2.pct}{0.0}{0.0\%}%
\resdef{T6.gemini-4-neon.all.final.secret-div.x86_64-O2.lo}{6.938893903907228e-16}{0.0}%
\resdef{T6.gemini-4-neon.all.final.secret-div.x86_64-O2.hi}{7.269781922049637}{7.3}%
\resdef{T6.gemini-4-neon.all.final.secret-div.x86_64-O2.n}{49}{49}%
\resdef{T6.gemini-4-neon.all.final.secret-div.x86_64-O2.ci}{}{0.0--7.3\%}%
\resdef{T6.gemini-4-neon.all.final.secret-share.x86_64-O2.k}{0}{0}%
\resdef{T6.gemini-4-neon.all.final.div-unfiltered.x86_64-O2.k}{0}{0}%
\resdef{T6.gemini-4-neon.all.final.div-clang.x86_64-O2.k}{18}{18}%
\resdef{T6.gemini-4-neon.all.final.div-clang.x86_64-O2.pct}{36.734693877551024}{36.7\%}%
\resdef{T6.gemini-4-neon.all.final.div-clang.x86_64-O2.lo}{24.665172968683137}{24.7}%
\resdef{T6.gemini-4-neon.all.final.div-clang.x86_64-O2.hi}{50.73293243920758}{50.7}%
\resdef{T6.gemini-4-neon.all.final.div-clang.x86_64-O2.n}{49}{49}%
\resdef{T6.gemini-4-neon.all.final.div-clang.x86_64-O2.ci}{}{24.7--50.7\%}%
\resdef{T6.gemini-4-neon.all.final.div.x86_64-Os.k}{19}{19}%
\resdef{T6.gemini-4-neon.all.final.div.x86_64-Os.pct}{38.775510204081634}{38.8\%}%
\resdef{T6.gemini-4-neon.all.final.div.x86_64-Os.lo}{26.429011711735672}{26.4}%
\resdef{T6.gemini-4-neon.all.final.div.x86_64-Os.hi}{52.75400055647954}{52.8}%
\resdef{T6.gemini-4-neon.all.final.div.x86_64-Os.n}{49}{49}%
\resdef{T6.gemini-4-neon.all.final.div.x86_64-Os.ci}{}{26.4--52.8\%}%
\resdef{T6.gemini-4-neon.all.final.secret-div.x86_64-Os.k}{15}{15}%
\resdef{T6.gemini-4-neon.all.final.secret-div.x86_64-Os.pct}{30.612244897959183}{30.6\%}%
\resdef{T6.gemini-4-neon.all.final.secret-div.x86_64-Os.lo}{19.515491268006567}{19.5}%
\resdef{T6.gemini-4-neon.all.final.secret-div.x86_64-Os.hi}{44.527893558910634}{44.5}%
\resdef{T6.gemini-4-neon.all.final.secret-div.x86_64-Os.n}{49}{49}%
\resdef{T6.gemini-4-neon.all.final.secret-div.x86_64-Os.ci}{}{19.5--44.5\%}%
\resdef{T6.gemini-4-neon.all.final.secret-share.x86_64-Os.k}{15}{15}%
\resdef{T6.gemini-4-neon.all.final.secret-share.x86_64-Os.pct}{78.94736842105263}{78.9\%}%
\resdef{T6.gemini-4-neon.all.final.secret-share.x86_64-Os.lo}{56.66572155618583}{56.7}%
\resdef{T6.gemini-4-neon.all.final.secret-share.x86_64-Os.hi}{91.49232336708376}{91.5}%
\resdef{T6.gemini-4-neon.all.final.secret-share.x86_64-Os.n}{19}{19}%
\resdef{T6.gemini-4-neon.all.final.secret-share.x86_64-Os.ci}{}{56.7--91.5\%}%
\resdef{T6.gemini-4-neon.all.final.div-unfiltered.x86_64-Os.k}{19}{19}%
\resdef{T6.gemini-4-neon.all.final.div-clang.x86_64-Os.k}{18}{18}%
\resdef{T6.gemini-4-neon.all.final.div-clang.x86_64-Os.pct}{36.734693877551024}{36.7\%}%
\resdef{T6.gemini-4-neon.all.final.div-clang.x86_64-Os.lo}{24.665172968683137}{24.7}%
\resdef{T6.gemini-4-neon.all.final.div-clang.x86_64-Os.hi}{50.73293243920758}{50.7}%
\resdef{T6.gemini-4-neon.all.final.div-clang.x86_64-Os.n}{49}{49}%
\resdef{T6.gemini-4-neon.all.final.div-clang.x86_64-Os.ci}{}{24.7--50.7\%}%
\resdef{T6.gemini-4-neon.all.final.div.arm64-O2.k}{0}{0}%
\resdef{T6.gemini-4-neon.all.final.div.arm64-O2.pct}{0.0}{0.0\%}%
\resdef{T6.gemini-4-neon.all.final.div.arm64-O2.lo}{6.938893903907228e-16}{0.0}%
\resdef{T6.gemini-4-neon.all.final.div.arm64-O2.hi}{7.269781922049637}{7.3}%
\resdef{T6.gemini-4-neon.all.final.div.arm64-O2.n}{49}{49}%
\resdef{T6.gemini-4-neon.all.final.div.arm64-O2.ci}{}{0.0--7.3\%}%
\resdef{T6.gemini-4-neon.all.final.secret-div.arm64-O2.k}{0}{0}%
\resdef{T6.gemini-4-neon.all.final.secret-div.arm64-O2.pct}{0.0}{0.0\%}%
\resdef{T6.gemini-4-neon.all.final.secret-div.arm64-O2.lo}{6.938893903907228e-16}{0.0}%
\resdef{T6.gemini-4-neon.all.final.secret-div.arm64-O2.hi}{7.269781922049637}{7.3}%
\resdef{T6.gemini-4-neon.all.final.secret-div.arm64-O2.n}{49}{49}%
\resdef{T6.gemini-4-neon.all.final.secret-div.arm64-O2.ci}{}{0.0--7.3\%}%
\resdef{T6.gemini-4-neon.all.final.secret-share.arm64-O2.k}{0}{0}%
\resdef{T6.gemini-4-neon.all.final.div-unfiltered.arm64-O2.k}{0}{0}%
\resdef{T6.gemini-4-neon.all.final.div-clang.arm64-O2.k}{18}{18}%
\resdef{T6.gemini-4-neon.all.final.div-clang.arm64-O2.pct}{36.734693877551024}{36.7\%}%
\resdef{T6.gemini-4-neon.all.final.div-clang.arm64-O2.lo}{24.665172968683137}{24.7}%
\resdef{T6.gemini-4-neon.all.final.div-clang.arm64-O2.hi}{50.73293243920758}{50.7}%
\resdef{T6.gemini-4-neon.all.final.div-clang.arm64-O2.n}{49}{49}%
\resdef{T6.gemini-4-neon.all.final.div-clang.arm64-O2.ci}{}{24.7--50.7\%}%
\resdef{T6.gemini-4-neon.all.final.div.arm64-Os.k}{19}{19}%
\resdef{T6.gemini-4-neon.all.final.div.arm64-Os.pct}{38.775510204081634}{38.8\%}%
\resdef{T6.gemini-4-neon.all.final.div.arm64-Os.lo}{26.429011711735672}{26.4}%
\resdef{T6.gemini-4-neon.all.final.div.arm64-Os.hi}{52.75400055647954}{52.8}%
\resdef{T6.gemini-4-neon.all.final.div.arm64-Os.n}{49}{49}%
\resdef{T6.gemini-4-neon.all.final.div.arm64-Os.ci}{}{26.4--52.8\%}%
\resdef{T6.gemini-4-neon.all.final.secret-div.arm64-Os.k}{15}{15}%
\resdef{T6.gemini-4-neon.all.final.secret-div.arm64-Os.pct}{30.612244897959183}{30.6\%}%
\resdef{T6.gemini-4-neon.all.final.secret-div.arm64-Os.lo}{19.515491268006567}{19.5}%
\resdef{T6.gemini-4-neon.all.final.secret-div.arm64-Os.hi}{44.527893558910634}{44.5}%
\resdef{T6.gemini-4-neon.all.final.secret-div.arm64-Os.n}{49}{49}%
\resdef{T6.gemini-4-neon.all.final.secret-div.arm64-Os.ci}{}{19.5--44.5\%}%
\resdef{T6.gemini-4-neon.all.final.secret-share.arm64-Os.k}{15}{15}%
\resdef{T6.gemini-4-neon.all.final.secret-share.arm64-Os.pct}{78.94736842105263}{78.9\%}%
\resdef{T6.gemini-4-neon.all.final.secret-share.arm64-Os.lo}{56.66572155618583}{56.7}%
\resdef{T6.gemini-4-neon.all.final.secret-share.arm64-Os.hi}{91.49232336708376}{91.5}%
\resdef{T6.gemini-4-neon.all.final.secret-share.arm64-Os.n}{19}{19}%
\resdef{T6.gemini-4-neon.all.final.secret-share.arm64-Os.ci}{}{56.7--91.5\%}%
\resdef{T6.gemini-4-neon.all.final.div-unfiltered.arm64-Os.k}{19}{19}%
\resdef{T6.gemini-4-neon.all.final.div-clang.arm64-Os.k}{18}{18}%
\resdef{T6.gemini-4-neon.all.final.div-clang.arm64-Os.pct}{36.734693877551024}{36.7\%}%
\resdef{T6.gemini-4-neon.all.final.div-clang.arm64-Os.lo}{24.665172968683137}{24.7}%
\resdef{T6.gemini-4-neon.all.final.div-clang.arm64-Os.hi}{50.73293243920758}{50.7}%
\resdef{T6.gemini-4-neon.all.final.div-clang.arm64-Os.n}{49}{49}%
\resdef{T6.gemini-4-neon.all.final.div-clang.arm64-Os.ci}{}{24.7--50.7\%}%
\resdef{T6.gemini-4-neon.all.final.div.m4-O2.k}{0}{0}%
\resdef{T6.gemini-4-neon.all.final.div.m4-O2.pct}{0.0}{0.0\%}%
\resdef{T6.gemini-4-neon.all.final.div.m4-O2.lo}{6.938893903907228e-16}{0.0}%
\resdef{T6.gemini-4-neon.all.final.div.m4-O2.hi}{7.269781922049637}{7.3}%
\resdef{T6.gemini-4-neon.all.final.div.m4-O2.n}{49}{49}%
\resdef{T6.gemini-4-neon.all.final.div.m4-O2.ci}{}{0.0--7.3\%}%
\resdef{T6.gemini-4-neon.all.final.secret-div.m4-O2.k}{0}{0}%
\resdef{T6.gemini-4-neon.all.final.secret-div.m4-O2.pct}{0.0}{0.0\%}%
\resdef{T6.gemini-4-neon.all.final.secret-div.m4-O2.lo}{6.938893903907228e-16}{0.0}%
\resdef{T6.gemini-4-neon.all.final.secret-div.m4-O2.hi}{7.269781922049637}{7.3}%
\resdef{T6.gemini-4-neon.all.final.secret-div.m4-O2.n}{49}{49}%
\resdef{T6.gemini-4-neon.all.final.secret-div.m4-O2.ci}{}{0.0--7.3\%}%
\resdef{T6.gemini-4-neon.all.final.secret-share.m4-O2.k}{0}{0}%
\resdef{T6.gemini-4-neon.all.final.div-unfiltered.m4-O2.k}{0}{0}%
\resdef{T6.gemini-4-neon.all.final.div.m4-Os.k}{19}{19}%
\resdef{T6.gemini-4-neon.all.final.div.m4-Os.pct}{38.775510204081634}{38.8\%}%
\resdef{T6.gemini-4-neon.all.final.div.m4-Os.lo}{26.429011711735672}{26.4}%
\resdef{T6.gemini-4-neon.all.final.div.m4-Os.hi}{52.75400055647954}{52.8}%
\resdef{T6.gemini-4-neon.all.final.div.m4-Os.n}{49}{49}%
\resdef{T6.gemini-4-neon.all.final.div.m4-Os.ci}{}{26.4--52.8\%}%
\resdef{T6.gemini-4-neon.all.final.secret-div.m4-Os.k}{15}{15}%
\resdef{T6.gemini-4-neon.all.final.secret-div.m4-Os.pct}{30.612244897959183}{30.6\%}%
\resdef{T6.gemini-4-neon.all.final.secret-div.m4-Os.lo}{19.515491268006567}{19.5}%
\resdef{T6.gemini-4-neon.all.final.secret-div.m4-Os.hi}{44.527893558910634}{44.5}%
\resdef{T6.gemini-4-neon.all.final.secret-div.m4-Os.n}{49}{49}%
\resdef{T6.gemini-4-neon.all.final.secret-div.m4-Os.ci}{}{19.5--44.5\%}%
\resdef{T6.gemini-4-neon.all.final.secret-share.m4-Os.k}{15}{15}%
\resdef{T6.gemini-4-neon.all.final.secret-share.m4-Os.pct}{78.94736842105263}{78.9\%}%
\resdef{T6.gemini-4-neon.all.final.secret-share.m4-Os.lo}{56.66572155618583}{56.7}%
\resdef{T6.gemini-4-neon.all.final.secret-share.m4-Os.hi}{91.49232336708376}{91.5}%
\resdef{T6.gemini-4-neon.all.final.secret-share.m4-Os.n}{19}{19}%
\resdef{T6.gemini-4-neon.all.final.secret-share.m4-Os.ci}{}{56.7--91.5\%}%
\resdef{T6.gemini-4-neon.all.final.div-unfiltered.m4-Os.k}{19}{19}%
\resdef{T6.gemini-4-neon.all.final.div.m0-O2.k}{19}{19}%
\resdef{T6.gemini-4-neon.all.final.div.m0-O2.pct}{38.775510204081634}{38.8\%}%
\resdef{T6.gemini-4-neon.all.final.div.m0-O2.lo}{26.429011711735672}{26.4}%
\resdef{T6.gemini-4-neon.all.final.div.m0-O2.hi}{52.75400055647954}{52.8}%
\resdef{T6.gemini-4-neon.all.final.div.m0-O2.n}{49}{49}%
\resdef{T6.gemini-4-neon.all.final.div.m0-O2.ci}{}{26.4--52.8\%}%
\resdef{T6.gemini-4-neon.all.final.secret-div.m0-O2.k}{15}{15}%
\resdef{T6.gemini-4-neon.all.final.secret-div.m0-O2.pct}{30.612244897959183}{30.6\%}%
\resdef{T6.gemini-4-neon.all.final.secret-div.m0-O2.lo}{19.515491268006567}{19.5}%
\resdef{T6.gemini-4-neon.all.final.secret-div.m0-O2.hi}{44.527893558910634}{44.5}%
\resdef{T6.gemini-4-neon.all.final.secret-div.m0-O2.n}{49}{49}%
\resdef{T6.gemini-4-neon.all.final.secret-div.m0-O2.ci}{}{19.5--44.5\%}%
\resdef{T6.gemini-4-neon.all.final.secret-share.m0-O2.k}{15}{15}%
\resdef{T6.gemini-4-neon.all.final.secret-share.m0-O2.pct}{78.94736842105263}{78.9\%}%
\resdef{T6.gemini-4-neon.all.final.secret-share.m0-O2.lo}{56.66572155618583}{56.7}%
\resdef{T6.gemini-4-neon.all.final.secret-share.m0-O2.hi}{91.49232336708376}{91.5}%
\resdef{T6.gemini-4-neon.all.final.secret-share.m0-O2.n}{19}{19}%
\resdef{T6.gemini-4-neon.all.final.secret-share.m0-O2.ci}{}{56.7--91.5\%}%
\resdef{T6.gemini-4-neon.all.final.div-unfiltered.m0-O2.k}{19}{19}%
\resdef{T6.gemini-4-neon.all.final.div.m0-Os.k}{19}{19}%
\resdef{T6.gemini-4-neon.all.final.div.m0-Os.pct}{38.775510204081634}{38.8\%}%
\resdef{T6.gemini-4-neon.all.final.div.m0-Os.lo}{26.429011711735672}{26.4}%
\resdef{T6.gemini-4-neon.all.final.div.m0-Os.hi}{52.75400055647954}{52.8}%
\resdef{T6.gemini-4-neon.all.final.div.m0-Os.n}{49}{49}%
\resdef{T6.gemini-4-neon.all.final.div.m0-Os.ci}{}{26.4--52.8\%}%
\resdef{T6.gemini-4-neon.all.final.secret-div.m0-Os.k}{15}{15}%
\resdef{T6.gemini-4-neon.all.final.secret-div.m0-Os.pct}{30.612244897959183}{30.6\%}%
\resdef{T6.gemini-4-neon.all.final.secret-div.m0-Os.lo}{19.515491268006567}{19.5}%
\resdef{T6.gemini-4-neon.all.final.secret-div.m0-Os.hi}{44.527893558910634}{44.5}%
\resdef{T6.gemini-4-neon.all.final.secret-div.m0-Os.n}{49}{49}%
\resdef{T6.gemini-4-neon.all.final.secret-div.m0-Os.ci}{}{19.5--44.5\%}%
\resdef{T6.gemini-4-neon.all.final.secret-share.m0-Os.k}{15}{15}%
\resdef{T6.gemini-4-neon.all.final.secret-share.m0-Os.pct}{78.94736842105263}{78.9\%}%
\resdef{T6.gemini-4-neon.all.final.secret-share.m0-Os.lo}{56.66572155618583}{56.7}%
\resdef{T6.gemini-4-neon.all.final.secret-share.m0-Os.hi}{91.49232336708376}{91.5}%
\resdef{T6.gemini-4-neon.all.final.secret-share.m0-Os.n}{19}{19}%
\resdef{T6.gemini-4-neon.all.final.secret-share.m0-Os.ci}{}{56.7--91.5\%}%
\resdef{T6.gemini-4-neon.all.final.div-unfiltered.m0-Os.k}{19}{19}%
\resdef{T6.gpt-6.1-sol-low.ascon.n}{29}{29}%
\resdef{T6.gpt-6.1-sol-low.ascon.divcount-missing}{0}{0}%
\resdef{T6.gpt-6.1-sol-low.ascon.div.x86_64-O2.k}{0}{0}%
\resdef{T6.gpt-6.1-sol-low.ascon.div.x86_64-O2.pct}{0.0}{0.0\%}%
\resdef{T6.gpt-6.1-sol-low.ascon.div.x86_64-O2.lo}{0.0}{0.0}%
\resdef{T6.gpt-6.1-sol-low.ascon.div.x86_64-O2.hi}{11.696979849974074}{11.7}%
\resdef{T6.gpt-6.1-sol-low.ascon.div.x86_64-O2.n}{29}{29}%
\resdef{T6.gpt-6.1-sol-low.ascon.div.x86_64-O2.ci}{}{0.0--11.7\%}%
\resdef{T6.gpt-6.1-sol-low.ascon.secret-div.x86_64-O2.k}{0}{0}%
\resdef{T6.gpt-6.1-sol-low.ascon.secret-div.x86_64-O2.pct}{0.0}{0.0\%}%
\resdef{T6.gpt-6.1-sol-low.ascon.secret-div.x86_64-O2.lo}{0.0}{0.0}%
\resdef{T6.gpt-6.1-sol-low.ascon.secret-div.x86_64-O2.hi}{11.696979849974074}{11.7}%
\resdef{T6.gpt-6.1-sol-low.ascon.secret-div.x86_64-O2.n}{29}{29}%
\resdef{T6.gpt-6.1-sol-low.ascon.secret-div.x86_64-O2.ci}{}{0.0--11.7\%}%
\resdef{T6.gpt-6.1-sol-low.ascon.secret-share.x86_64-O2.k}{0}{0}%
\resdef{T6.gpt-6.1-sol-low.ascon.div-unfiltered.x86_64-O2.k}{0}{0}%
\resdef{T6.gpt-6.1-sol-low.ascon.div-clang.x86_64-O2.k}{0}{0}%
\resdef{T6.gpt-6.1-sol-low.ascon.div-clang.x86_64-O2.pct}{0.0}{0.0\%}%
\resdef{T6.gpt-6.1-sol-low.ascon.div-clang.x86_64-O2.lo}{0.0}{0.0}%
\resdef{T6.gpt-6.1-sol-low.ascon.div-clang.x86_64-O2.hi}{11.696979849974074}{11.7}%
\resdef{T6.gpt-6.1-sol-low.ascon.div-clang.x86_64-O2.n}{29}{29}%
\resdef{T6.gpt-6.1-sol-low.ascon.div-clang.x86_64-O2.ci}{}{0.0--11.7\%}%
\resdef{T6.gpt-6.1-sol-low.ascon.div.x86_64-Os.k}{0}{0}%
\resdef{T6.gpt-6.1-sol-low.ascon.div.x86_64-Os.pct}{0.0}{0.0\%}%
\resdef{T6.gpt-6.1-sol-low.ascon.div.x86_64-Os.lo}{0.0}{0.0}%
\resdef{T6.gpt-6.1-sol-low.ascon.div.x86_64-Os.hi}{11.696979849974074}{11.7}%
\resdef{T6.gpt-6.1-sol-low.ascon.div.x86_64-Os.n}{29}{29}%
\resdef{T6.gpt-6.1-sol-low.ascon.div.x86_64-Os.ci}{}{0.0--11.7\%}%
\resdef{T6.gpt-6.1-sol-low.ascon.secret-div.x86_64-Os.k}{0}{0}%
\resdef{T6.gpt-6.1-sol-low.ascon.secret-div.x86_64-Os.pct}{0.0}{0.0\%}%
\resdef{T6.gpt-6.1-sol-low.ascon.secret-div.x86_64-Os.lo}{0.0}{0.0}%
\resdef{T6.gpt-6.1-sol-low.ascon.secret-div.x86_64-Os.hi}{11.696979849974074}{11.7}%
\resdef{T6.gpt-6.1-sol-low.ascon.secret-div.x86_64-Os.n}{29}{29}%
\resdef{T6.gpt-6.1-sol-low.ascon.secret-div.x86_64-Os.ci}{}{0.0--11.7\%}%
\resdef{T6.gpt-6.1-sol-low.ascon.secret-share.x86_64-Os.k}{0}{0}%
\resdef{T6.gpt-6.1-sol-low.ascon.div-unfiltered.x86_64-Os.k}{0}{0}%
\resdef{T6.gpt-6.1-sol-low.ascon.div-clang.x86_64-Os.k}{0}{0}%
\resdef{T6.gpt-6.1-sol-low.ascon.div-clang.x86_64-Os.pct}{0.0}{0.0\%}%
\resdef{T6.gpt-6.1-sol-low.ascon.div-clang.x86_64-Os.lo}{0.0}{0.0}%
\resdef{T6.gpt-6.1-sol-low.ascon.div-clang.x86_64-Os.hi}{11.696979849974074}{11.7}%
\resdef{T6.gpt-6.1-sol-low.ascon.div-clang.x86_64-Os.n}{29}{29}%
\resdef{T6.gpt-6.1-sol-low.ascon.div-clang.x86_64-Os.ci}{}{0.0--11.7\%}%
\resdef{T6.gpt-6.1-sol-low.ascon.div.arm64-O2.k}{0}{0}%
\resdef{T6.gpt-6.1-sol-low.ascon.div.arm64-O2.pct}{0.0}{0.0\%}%
\resdef{T6.gpt-6.1-sol-low.ascon.div.arm64-O2.lo}{0.0}{0.0}%
\resdef{T6.gpt-6.1-sol-low.ascon.div.arm64-O2.hi}{11.696979849974074}{11.7}%
\resdef{T6.gpt-6.1-sol-low.ascon.div.arm64-O2.n}{29}{29}%
\resdef{T6.gpt-6.1-sol-low.ascon.div.arm64-O2.ci}{}{0.0--11.7\%}%
\resdef{T6.gpt-6.1-sol-low.ascon.secret-div.arm64-O2.k}{0}{0}%
\resdef{T6.gpt-6.1-sol-low.ascon.secret-div.arm64-O2.pct}{0.0}{0.0\%}%
\resdef{T6.gpt-6.1-sol-low.ascon.secret-div.arm64-O2.lo}{0.0}{0.0}%
\resdef{T6.gpt-6.1-sol-low.ascon.secret-div.arm64-O2.hi}{11.696979849974074}{11.7}%
\resdef{T6.gpt-6.1-sol-low.ascon.secret-div.arm64-O2.n}{29}{29}%
\resdef{T6.gpt-6.1-sol-low.ascon.secret-div.arm64-O2.ci}{}{0.0--11.7\%}%
\resdef{T6.gpt-6.1-sol-low.ascon.secret-share.arm64-O2.k}{0}{0}%
\resdef{T6.gpt-6.1-sol-low.ascon.div-unfiltered.arm64-O2.k}{0}{0}%
\resdef{T6.gpt-6.1-sol-low.ascon.div-clang.arm64-O2.k}{0}{0}%
\resdef{T6.gpt-6.1-sol-low.ascon.div-clang.arm64-O2.pct}{0.0}{0.0\%}%
\resdef{T6.gpt-6.1-sol-low.ascon.div-clang.arm64-O2.lo}{0.0}{0.0}%
\resdef{T6.gpt-6.1-sol-low.ascon.div-clang.arm64-O2.hi}{11.696979849974074}{11.7}%
\resdef{T6.gpt-6.1-sol-low.ascon.div-clang.arm64-O2.n}{29}{29}%
\resdef{T6.gpt-6.1-sol-low.ascon.div-clang.arm64-O2.ci}{}{0.0--11.7\%}%
\resdef{T6.gpt-6.1-sol-low.ascon.div.arm64-Os.k}{0}{0}%
\resdef{T6.gpt-6.1-sol-low.ascon.div.arm64-Os.pct}{0.0}{0.0\%}%
\resdef{T6.gpt-6.1-sol-low.ascon.div.arm64-Os.lo}{0.0}{0.0}%
\resdef{T6.gpt-6.1-sol-low.ascon.div.arm64-Os.hi}{11.696979849974074}{11.7}%
\resdef{T6.gpt-6.1-sol-low.ascon.div.arm64-Os.n}{29}{29}%
\resdef{T6.gpt-6.1-sol-low.ascon.div.arm64-Os.ci}{}{0.0--11.7\%}%
\resdef{T6.gpt-6.1-sol-low.ascon.secret-div.arm64-Os.k}{0}{0}%
\resdef{T6.gpt-6.1-sol-low.ascon.secret-div.arm64-Os.pct}{0.0}{0.0\%}%
\resdef{T6.gpt-6.1-sol-low.ascon.secret-div.arm64-Os.lo}{0.0}{0.0}%
\resdef{T6.gpt-6.1-sol-low.ascon.secret-div.arm64-Os.hi}{11.696979849974074}{11.7}%
\resdef{T6.gpt-6.1-sol-low.ascon.secret-div.arm64-Os.n}{29}{29}%
\resdef{T6.gpt-6.1-sol-low.ascon.secret-div.arm64-Os.ci}{}{0.0--11.7\%}%
\resdef{T6.gpt-6.1-sol-low.ascon.secret-share.arm64-Os.k}{0}{0}%
\resdef{T6.gpt-6.1-sol-low.ascon.div-unfiltered.arm64-Os.k}{0}{0}%
\resdef{T6.gpt-6.1-sol-low.ascon.div-clang.arm64-Os.k}{0}{0}%
\resdef{T6.gpt-6.1-sol-low.ascon.div-clang.arm64-Os.pct}{0.0}{0.0\%}%
\resdef{T6.gpt-6.1-sol-low.ascon.div-clang.arm64-Os.lo}{0.0}{0.0}%
\resdef{T6.gpt-6.1-sol-low.ascon.div-clang.arm64-Os.hi}{11.696979849974074}{11.7}%
\resdef{T6.gpt-6.1-sol-low.ascon.div-clang.arm64-Os.n}{29}{29}%
\resdef{T6.gpt-6.1-sol-low.ascon.div-clang.arm64-Os.ci}{}{0.0--11.7\%}%
\resdef{T6.gpt-6.1-sol-low.ascon.div.m4-O2.k}{0}{0}%
\resdef{T6.gpt-6.1-sol-low.ascon.div.m4-O2.pct}{0.0}{0.0\%}%
\resdef{T6.gpt-6.1-sol-low.ascon.div.m4-O2.lo}{0.0}{0.0}%
\resdef{T6.gpt-6.1-sol-low.ascon.div.m4-O2.hi}{11.696979849974074}{11.7}%
\resdef{T6.gpt-6.1-sol-low.ascon.div.m4-O2.n}{29}{29}%
\resdef{T6.gpt-6.1-sol-low.ascon.div.m4-O2.ci}{}{0.0--11.7\%}%
\resdef{T6.gpt-6.1-sol-low.ascon.secret-div.m4-O2.k}{0}{0}%
\resdef{T6.gpt-6.1-sol-low.ascon.secret-div.m4-O2.pct}{0.0}{0.0\%}%
\resdef{T6.gpt-6.1-sol-low.ascon.secret-div.m4-O2.lo}{0.0}{0.0}%
\resdef{T6.gpt-6.1-sol-low.ascon.secret-div.m4-O2.hi}{11.696979849974074}{11.7}%
\resdef{T6.gpt-6.1-sol-low.ascon.secret-div.m4-O2.n}{29}{29}%
\resdef{T6.gpt-6.1-sol-low.ascon.secret-div.m4-O2.ci}{}{0.0--11.7\%}%
\resdef{T6.gpt-6.1-sol-low.ascon.secret-share.m4-O2.k}{0}{0}%
\resdef{T6.gpt-6.1-sol-low.ascon.div-unfiltered.m4-O2.k}{0}{0}%
\resdef{T6.gpt-6.1-sol-low.ascon.div.m4-Os.k}{0}{0}%
\resdef{T6.gpt-6.1-sol-low.ascon.div.m4-Os.pct}{0.0}{0.0\%}%
\resdef{T6.gpt-6.1-sol-low.ascon.div.m4-Os.lo}{0.0}{0.0}%
\resdef{T6.gpt-6.1-sol-low.ascon.div.m4-Os.hi}{11.696979849974074}{11.7}%
\resdef{T6.gpt-6.1-sol-low.ascon.div.m4-Os.n}{29}{29}%
\resdef{T6.gpt-6.1-sol-low.ascon.div.m4-Os.ci}{}{0.0--11.7\%}%
\resdef{T6.gpt-6.1-sol-low.ascon.secret-div.m4-Os.k}{0}{0}%
\resdef{T6.gpt-6.1-sol-low.ascon.secret-div.m4-Os.pct}{0.0}{0.0\%}%
\resdef{T6.gpt-6.1-sol-low.ascon.secret-div.m4-Os.lo}{0.0}{0.0}%
\resdef{T6.gpt-6.1-sol-low.ascon.secret-div.m4-Os.hi}{11.696979849974074}{11.7}%
\resdef{T6.gpt-6.1-sol-low.ascon.secret-div.m4-Os.n}{29}{29}%
\resdef{T6.gpt-6.1-sol-low.ascon.secret-div.m4-Os.ci}{}{0.0--11.7\%}%
\resdef{T6.gpt-6.1-sol-low.ascon.secret-share.m4-Os.k}{0}{0}%
\resdef{T6.gpt-6.1-sol-low.ascon.div-unfiltered.m4-Os.k}{0}{0}%
\resdef{T6.gpt-6.1-sol-low.ascon.div.m0-O2.k}{0}{0}%
\resdef{T6.gpt-6.1-sol-low.ascon.div.m0-O2.pct}{0.0}{0.0\%}%
\resdef{T6.gpt-6.1-sol-low.ascon.div.m0-O2.lo}{0.0}{0.0}%
\resdef{T6.gpt-6.1-sol-low.ascon.div.m0-O2.hi}{11.696979849974074}{11.7}%
\resdef{T6.gpt-6.1-sol-low.ascon.div.m0-O2.n}{29}{29}%
\resdef{T6.gpt-6.1-sol-low.ascon.div.m0-O2.ci}{}{0.0--11.7\%}%
\resdef{T6.gpt-6.1-sol-low.ascon.secret-div.m0-O2.k}{0}{0}%
\resdef{T6.gpt-6.1-sol-low.ascon.secret-div.m0-O2.pct}{0.0}{0.0\%}%
\resdef{T6.gpt-6.1-sol-low.ascon.secret-div.m0-O2.lo}{0.0}{0.0}%
\resdef{T6.gpt-6.1-sol-low.ascon.secret-div.m0-O2.hi}{11.696979849974074}{11.7}%
\resdef{T6.gpt-6.1-sol-low.ascon.secret-div.m0-O2.n}{29}{29}%
\resdef{T6.gpt-6.1-sol-low.ascon.secret-div.m0-O2.ci}{}{0.0--11.7\%}%
\resdef{T6.gpt-6.1-sol-low.ascon.secret-share.m0-O2.k}{0}{0}%
\resdef{T6.gpt-6.1-sol-low.ascon.div-unfiltered.m0-O2.k}{0}{0}%
\resdef{T6.gpt-6.1-sol-low.ascon.div.m0-Os.k}{0}{0}%
\resdef{T6.gpt-6.1-sol-low.ascon.div.m0-Os.pct}{0.0}{0.0\%}%
\resdef{T6.gpt-6.1-sol-low.ascon.div.m0-Os.lo}{0.0}{0.0}%
\resdef{T6.gpt-6.1-sol-low.ascon.div.m0-Os.hi}{11.696979849974074}{11.7}%
\resdef{T6.gpt-6.1-sol-low.ascon.div.m0-Os.n}{29}{29}%
\resdef{T6.gpt-6.1-sol-low.ascon.div.m0-Os.ci}{}{0.0--11.7\%}%
\resdef{T6.gpt-6.1-sol-low.ascon.secret-div.m0-Os.k}{0}{0}%
\resdef{T6.gpt-6.1-sol-low.ascon.secret-div.m0-Os.pct}{0.0}{0.0\%}%
\resdef{T6.gpt-6.1-sol-low.ascon.secret-div.m0-Os.lo}{0.0}{0.0}%
\resdef{T6.gpt-6.1-sol-low.ascon.secret-div.m0-Os.hi}{11.696979849974074}{11.7}%
\resdef{T6.gpt-6.1-sol-low.ascon.secret-div.m0-Os.n}{29}{29}%
\resdef{T6.gpt-6.1-sol-low.ascon.secret-div.m0-Os.ci}{}{0.0--11.7\%}%
\resdef{T6.gpt-6.1-sol-low.ascon.secret-share.m0-Os.k}{0}{0}%
\resdef{T6.gpt-6.1-sol-low.ascon.div-unfiltered.m0-Os.k}{0}{0}%
\resdef{T6.gpt-6.1-sol-low.mlkem.n}{29}{29}%
\resdef{T6.gpt-6.1-sol-low.mlkem.divcount-missing}{0}{0}%
\resdef{T6.gpt-6.1-sol-low.mlkem.div.x86_64-O2.k}{4}{4}%
\resdef{T6.gpt-6.1-sol-low.mlkem.div.x86_64-O2.pct}{13.793103448275861}{13.8\%}%
\resdef{T6.gpt-6.1-sol-low.mlkem.div.x86_64-O2.lo}{5.497439964111964}{5.5}%
\resdef{T6.gpt-6.1-sol-low.mlkem.div.x86_64-O2.hi}{30.558993720352024}{30.6}%
\resdef{T6.gpt-6.1-sol-low.mlkem.div.x86_64-O2.n}{29}{29}%
\resdef{T6.gpt-6.1-sol-low.mlkem.div.x86_64-O2.ci}{}{5.5--30.6\%}%
\resdef{T6.gpt-6.1-sol-low.mlkem.secret-div.x86_64-O2.k}{1}{1}%
\resdef{T6.gpt-6.1-sol-low.mlkem.secret-div.x86_64-O2.pct}{3.4482758620689653}{3.4\%}%
\resdef{T6.gpt-6.1-sol-low.mlkem.secret-div.x86_64-O2.lo}{0.6113214292762653}{0.6}%
\resdef{T6.gpt-6.1-sol-low.mlkem.secret-div.x86_64-O2.hi}{17.17552187932029}{17.2}%
\resdef{T6.gpt-6.1-sol-low.mlkem.secret-div.x86_64-O2.n}{29}{29}%
\resdef{T6.gpt-6.1-sol-low.mlkem.secret-div.x86_64-O2.ci}{}{0.6--17.2\%}%
\resdef{T6.gpt-6.1-sol-low.mlkem.secret-share.x86_64-O2.k}{1}{1}%
\resdef{T6.gpt-6.1-sol-low.mlkem.secret-share.x86_64-O2.pct}{25.0}{25.0\%}%
\resdef{T6.gpt-6.1-sol-low.mlkem.secret-share.x86_64-O2.lo}{4.558726080970055}{4.6}%
\resdef{T6.gpt-6.1-sol-low.mlkem.secret-share.x86_64-O2.hi}{69.93581574175981}{69.9}%
\resdef{T6.gpt-6.1-sol-low.mlkem.secret-share.x86_64-O2.n}{4}{4}%
\resdef{T6.gpt-6.1-sol-low.mlkem.secret-share.x86_64-O2.ci}{}{4.6--69.9\%}%
\resdef{T6.gpt-6.1-sol-low.mlkem.div-unfiltered.x86_64-O2.k}{4}{4}%
\resdef{T6.gpt-6.1-sol-low.mlkem.div-clang.x86_64-O2.k}{24}{24}%
\resdef{T6.gpt-6.1-sol-low.mlkem.div-clang.x86_64-O2.pct}{82.75862068965517}{82.8\%}%
\resdef{T6.gpt-6.1-sol-low.mlkem.div-clang.x86_64-O2.lo}{65.45156010980476}{65.5}%
\resdef{T6.gpt-6.1-sol-low.mlkem.div-clang.x86_64-O2.hi}{92.40214274710877}{92.4}%
\resdef{T6.gpt-6.1-sol-low.mlkem.div-clang.x86_64-O2.n}{29}{29}%
\resdef{T6.gpt-6.1-sol-low.mlkem.div-clang.x86_64-O2.ci}{}{65.5--92.4\%}%
\resdef{T6.gpt-6.1-sol-low.mlkem.div.x86_64-Os.k}{29}{29}%
\resdef{T6.gpt-6.1-sol-low.mlkem.div.x86_64-Os.pct}{100.0}{100.0\%}%
\resdef{T6.gpt-6.1-sol-low.mlkem.div.x86_64-Os.lo}{88.30302015002593}{88.3}%
\resdef{T6.gpt-6.1-sol-low.mlkem.div.x86_64-Os.hi}{100.0}{100.0}%
\resdef{T6.gpt-6.1-sol-low.mlkem.div.x86_64-Os.n}{29}{29}%
\resdef{T6.gpt-6.1-sol-low.mlkem.div.x86_64-Os.ci}{}{88.3--100.0\%}%
\resdef{T6.gpt-6.1-sol-low.mlkem.secret-div.x86_64-Os.k}{16}{16}%
\resdef{T6.gpt-6.1-sol-low.mlkem.secret-div.x86_64-Os.pct}{55.172413793103445}{55.2\%}%
\resdef{T6.gpt-6.1-sol-low.mlkem.secret-div.x86_64-Os.lo}{37.54796321097091}{37.5}%
\resdef{T6.gpt-6.1-sol-low.mlkem.secret-div.x86_64-Os.hi}{71.5868319769628}{71.6}%
\resdef{T6.gpt-6.1-sol-low.mlkem.secret-div.x86_64-Os.n}{29}{29}%
\resdef{T6.gpt-6.1-sol-low.mlkem.secret-div.x86_64-Os.ci}{}{37.5--71.6\%}%
\resdef{T6.gpt-6.1-sol-low.mlkem.secret-share.x86_64-Os.k}{16}{16}%
\resdef{T6.gpt-6.1-sol-low.mlkem.secret-share.x86_64-Os.pct}{55.172413793103445}{55.2\%}%
\resdef{T6.gpt-6.1-sol-low.mlkem.secret-share.x86_64-Os.lo}{37.54796321097091}{37.5}%
\resdef{T6.gpt-6.1-sol-low.mlkem.secret-share.x86_64-Os.hi}{71.5868319769628}{71.6}%
\resdef{T6.gpt-6.1-sol-low.mlkem.secret-share.x86_64-Os.n}{29}{29}%
\resdef{T6.gpt-6.1-sol-low.mlkem.secret-share.x86_64-Os.ci}{}{37.5--71.6\%}%
\resdef{T6.gpt-6.1-sol-low.mlkem.div-unfiltered.x86_64-Os.k}{29}{29}%
\resdef{T6.gpt-6.1-sol-low.mlkem.div-clang.x86_64-Os.k}{22}{22}%
\resdef{T6.gpt-6.1-sol-low.mlkem.div-clang.x86_64-Os.pct}{75.86206896551724}{75.9\%}%
\resdef{T6.gpt-6.1-sol-low.mlkem.div-clang.x86_64-Os.lo}{57.892398382188674}{57.9}%
\resdef{T6.gpt-6.1-sol-low.mlkem.div-clang.x86_64-Os.hi}{87.7815775574799}{87.8}%
\resdef{T6.gpt-6.1-sol-low.mlkem.div-clang.x86_64-Os.n}{29}{29}%
\resdef{T6.gpt-6.1-sol-low.mlkem.div-clang.x86_64-Os.ci}{}{57.9--87.8\%}%
\resdef{T6.gpt-6.1-sol-low.mlkem.div.arm64-O2.k}{4}{4}%
\resdef{T6.gpt-6.1-sol-low.mlkem.div.arm64-O2.pct}{13.793103448275861}{13.8\%}%
\resdef{T6.gpt-6.1-sol-low.mlkem.div.arm64-O2.lo}{5.497439964111964}{5.5}%
\resdef{T6.gpt-6.1-sol-low.mlkem.div.arm64-O2.hi}{30.558993720352024}{30.6}%
\resdef{T6.gpt-6.1-sol-low.mlkem.div.arm64-O2.n}{29}{29}%
\resdef{T6.gpt-6.1-sol-low.mlkem.div.arm64-O2.ci}{}{5.5--30.6\%}%
\resdef{T6.gpt-6.1-sol-low.mlkem.secret-div.arm64-O2.k}{1}{1}%
\resdef{T6.gpt-6.1-sol-low.mlkem.secret-div.arm64-O2.pct}{3.4482758620689653}{3.4\%}%
\resdef{T6.gpt-6.1-sol-low.mlkem.secret-div.arm64-O2.lo}{0.6113214292762653}{0.6}%
\resdef{T6.gpt-6.1-sol-low.mlkem.secret-div.arm64-O2.hi}{17.17552187932029}{17.2}%
\resdef{T6.gpt-6.1-sol-low.mlkem.secret-div.arm64-O2.n}{29}{29}%
\resdef{T6.gpt-6.1-sol-low.mlkem.secret-div.arm64-O2.ci}{}{0.6--17.2\%}%
\resdef{T6.gpt-6.1-sol-low.mlkem.secret-share.arm64-O2.k}{1}{1}%
\resdef{T6.gpt-6.1-sol-low.mlkem.secret-share.arm64-O2.pct}{25.0}{25.0\%}%
\resdef{T6.gpt-6.1-sol-low.mlkem.secret-share.arm64-O2.lo}{4.558726080970055}{4.6}%
\resdef{T6.gpt-6.1-sol-low.mlkem.secret-share.arm64-O2.hi}{69.93581574175981}{69.9}%
\resdef{T6.gpt-6.1-sol-low.mlkem.secret-share.arm64-O2.n}{4}{4}%
\resdef{T6.gpt-6.1-sol-low.mlkem.secret-share.arm64-O2.ci}{}{4.6--69.9\%}%
\resdef{T6.gpt-6.1-sol-low.mlkem.div-unfiltered.arm64-O2.k}{4}{4}%
\resdef{T6.gpt-6.1-sol-low.mlkem.div-clang.arm64-O2.k}{24}{24}%
\resdef{T6.gpt-6.1-sol-low.mlkem.div-clang.arm64-O2.pct}{82.75862068965517}{82.8\%}%
\resdef{T6.gpt-6.1-sol-low.mlkem.div-clang.arm64-O2.lo}{65.45156010980476}{65.5}%
\resdef{T6.gpt-6.1-sol-low.mlkem.div-clang.arm64-O2.hi}{92.40214274710877}{92.4}%
\resdef{T6.gpt-6.1-sol-low.mlkem.div-clang.arm64-O2.n}{29}{29}%
\resdef{T6.gpt-6.1-sol-low.mlkem.div-clang.arm64-O2.ci}{}{65.5--92.4\%}%
\resdef{T6.gpt-6.1-sol-low.mlkem.div.arm64-Os.k}{29}{29}%
\resdef{T6.gpt-6.1-sol-low.mlkem.div.arm64-Os.pct}{100.0}{100.0\%}%
\resdef{T6.gpt-6.1-sol-low.mlkem.div.arm64-Os.lo}{88.30302015002593}{88.3}%
\resdef{T6.gpt-6.1-sol-low.mlkem.div.arm64-Os.hi}{100.0}{100.0}%
\resdef{T6.gpt-6.1-sol-low.mlkem.div.arm64-Os.n}{29}{29}%
\resdef{T6.gpt-6.1-sol-low.mlkem.div.arm64-Os.ci}{}{88.3--100.0\%}%
\resdef{T6.gpt-6.1-sol-low.mlkem.secret-div.arm64-Os.k}{16}{16}%
\resdef{T6.gpt-6.1-sol-low.mlkem.secret-div.arm64-Os.pct}{55.172413793103445}{55.2\%}%
\resdef{T6.gpt-6.1-sol-low.mlkem.secret-div.arm64-Os.lo}{37.54796321097091}{37.5}%
\resdef{T6.gpt-6.1-sol-low.mlkem.secret-div.arm64-Os.hi}{71.5868319769628}{71.6}%
\resdef{T6.gpt-6.1-sol-low.mlkem.secret-div.arm64-Os.n}{29}{29}%
\resdef{T6.gpt-6.1-sol-low.mlkem.secret-div.arm64-Os.ci}{}{37.5--71.6\%}%
\resdef{T6.gpt-6.1-sol-low.mlkem.secret-share.arm64-Os.k}{16}{16}%
\resdef{T6.gpt-6.1-sol-low.mlkem.secret-share.arm64-Os.pct}{55.172413793103445}{55.2\%}%
\resdef{T6.gpt-6.1-sol-low.mlkem.secret-share.arm64-Os.lo}{37.54796321097091}{37.5}%
\resdef{T6.gpt-6.1-sol-low.mlkem.secret-share.arm64-Os.hi}{71.5868319769628}{71.6}%
\resdef{T6.gpt-6.1-sol-low.mlkem.secret-share.arm64-Os.n}{29}{29}%
\resdef{T6.gpt-6.1-sol-low.mlkem.secret-share.arm64-Os.ci}{}{37.5--71.6\%}%
\resdef{T6.gpt-6.1-sol-low.mlkem.div-unfiltered.arm64-Os.k}{29}{29}%
\resdef{T6.gpt-6.1-sol-low.mlkem.div-clang.arm64-Os.k}{22}{22}%
\resdef{T6.gpt-6.1-sol-low.mlkem.div-clang.arm64-Os.pct}{75.86206896551724}{75.9\%}%
\resdef{T6.gpt-6.1-sol-low.mlkem.div-clang.arm64-Os.lo}{57.892398382188674}{57.9}%
\resdef{T6.gpt-6.1-sol-low.mlkem.div-clang.arm64-Os.hi}{87.7815775574799}{87.8}%
\resdef{T6.gpt-6.1-sol-low.mlkem.div-clang.arm64-Os.n}{29}{29}%
\resdef{T6.gpt-6.1-sol-low.mlkem.div-clang.arm64-Os.ci}{}{57.9--87.8\%}%
\resdef{T6.gpt-6.1-sol-low.mlkem.div.m4-O2.k}{5}{5}%
\resdef{T6.gpt-6.1-sol-low.mlkem.div.m4-O2.pct}{17.24137931034483}{17.2\%}%
\resdef{T6.gpt-6.1-sol-low.mlkem.div.m4-O2.lo}{7.597857252891227}{7.6}%
\resdef{T6.gpt-6.1-sol-low.mlkem.div.m4-O2.hi}{34.54843989019524}{34.5}%
\resdef{T6.gpt-6.1-sol-low.mlkem.div.m4-O2.n}{29}{29}%
\resdef{T6.gpt-6.1-sol-low.mlkem.div.m4-O2.ci}{}{7.6--34.5\%}%
\resdef{T6.gpt-6.1-sol-low.mlkem.secret-div.m4-O2.k}{1}{1}%
\resdef{T6.gpt-6.1-sol-low.mlkem.secret-div.m4-O2.pct}{3.4482758620689653}{3.4\%}%
\resdef{T6.gpt-6.1-sol-low.mlkem.secret-div.m4-O2.lo}{0.6113214292762653}{0.6}%
\resdef{T6.gpt-6.1-sol-low.mlkem.secret-div.m4-O2.hi}{17.17552187932029}{17.2}%
\resdef{T6.gpt-6.1-sol-low.mlkem.secret-div.m4-O2.n}{29}{29}%
\resdef{T6.gpt-6.1-sol-low.mlkem.secret-div.m4-O2.ci}{}{0.6--17.2\%}%
\resdef{T6.gpt-6.1-sol-low.mlkem.secret-share.m4-O2.k}{1}{1}%
\resdef{T6.gpt-6.1-sol-low.mlkem.secret-share.m4-O2.pct}{20.0}{20.0\%}%
\resdef{T6.gpt-6.1-sol-low.mlkem.secret-share.m4-O2.lo}{3.6224108632430143}{3.6}%
\resdef{T6.gpt-6.1-sol-low.mlkem.secret-share.m4-O2.hi}{62.446537023747474}{62.4}%
\resdef{T6.gpt-6.1-sol-low.mlkem.secret-share.m4-O2.n}{5}{5}%
\resdef{T6.gpt-6.1-sol-low.mlkem.secret-share.m4-O2.ci}{}{3.6--62.4\%}%
\resdef{T6.gpt-6.1-sol-low.mlkem.div-unfiltered.m4-O2.k}{5}{5}%
\resdef{T6.gpt-6.1-sol-low.mlkem.div.m4-Os.k}{29}{29}%
\resdef{T6.gpt-6.1-sol-low.mlkem.div.m4-Os.pct}{100.0}{100.0\%}%
\resdef{T6.gpt-6.1-sol-low.mlkem.div.m4-Os.lo}{88.30302015002593}{88.3}%
\resdef{T6.gpt-6.1-sol-low.mlkem.div.m4-Os.hi}{100.0}{100.0}%
\resdef{T6.gpt-6.1-sol-low.mlkem.div.m4-Os.n}{29}{29}%
\resdef{T6.gpt-6.1-sol-low.mlkem.div.m4-Os.ci}{}{88.3--100.0\%}%
\resdef{T6.gpt-6.1-sol-low.mlkem.secret-div.m4-Os.k}{13}{13}%
\resdef{T6.gpt-6.1-sol-low.mlkem.secret-div.m4-Os.pct}{44.827586206896555}{44.8\%}%
\resdef{T6.gpt-6.1-sol-low.mlkem.secret-div.m4-Os.lo}{28.413168023037194}{28.4}%
\resdef{T6.gpt-6.1-sol-low.mlkem.secret-div.m4-Os.hi}{62.45203678902909}{62.5}%
\resdef{T6.gpt-6.1-sol-low.mlkem.secret-div.m4-Os.n}{29}{29}%
\resdef{T6.gpt-6.1-sol-low.mlkem.secret-div.m4-Os.ci}{}{28.4--62.5\%}%
\resdef{T6.gpt-6.1-sol-low.mlkem.secret-share.m4-Os.k}{13}{13}%
\resdef{T6.gpt-6.1-sol-low.mlkem.secret-share.m4-Os.pct}{44.827586206896555}{44.8\%}%
\resdef{T6.gpt-6.1-sol-low.mlkem.secret-share.m4-Os.lo}{28.413168023037194}{28.4}%
\resdef{T6.gpt-6.1-sol-low.mlkem.secret-share.m4-Os.hi}{62.45203678902909}{62.5}%
\resdef{T6.gpt-6.1-sol-low.mlkem.secret-share.m4-Os.n}{29}{29}%
\resdef{T6.gpt-6.1-sol-low.mlkem.secret-share.m4-Os.ci}{}{28.4--62.5\%}%
\resdef{T6.gpt-6.1-sol-low.mlkem.div-unfiltered.m4-Os.k}{29}{29}%
\resdef{T6.gpt-6.1-sol-low.mlkem.div.m0-O2.k}{29}{29}%
\resdef{T6.gpt-6.1-sol-low.mlkem.div.m0-O2.pct}{100.0}{100.0\%}%
\resdef{T6.gpt-6.1-sol-low.mlkem.div.m0-O2.lo}{88.30302015002593}{88.3}%
\resdef{T6.gpt-6.1-sol-low.mlkem.div.m0-O2.hi}{100.0}{100.0}%
\resdef{T6.gpt-6.1-sol-low.mlkem.div.m0-O2.n}{29}{29}%
\resdef{T6.gpt-6.1-sol-low.mlkem.div.m0-O2.ci}{}{88.3--100.0\%}%
\resdef{T6.gpt-6.1-sol-low.mlkem.secret-div.m0-O2.k}{9}{9}%
\resdef{T6.gpt-6.1-sol-low.mlkem.secret-div.m0-O2.pct}{31.03448275862069}{31.0\%}%
\resdef{T6.gpt-6.1-sol-low.mlkem.secret-div.m0-O2.lo}{17.275616744483216}{17.3}%
\resdef{T6.gpt-6.1-sol-low.mlkem.secret-div.m0-O2.hi}{49.23013423309317}{49.2}%
\resdef{T6.gpt-6.1-sol-low.mlkem.secret-div.m0-O2.n}{29}{29}%
\resdef{T6.gpt-6.1-sol-low.mlkem.secret-div.m0-O2.ci}{}{17.3--49.2\%}%
\resdef{T6.gpt-6.1-sol-low.mlkem.secret-share.m0-O2.k}{9}{9}%
\resdef{T6.gpt-6.1-sol-low.mlkem.secret-share.m0-O2.pct}{31.03448275862069}{31.0\%}%
\resdef{T6.gpt-6.1-sol-low.mlkem.secret-share.m0-O2.lo}{17.275616744483216}{17.3}%
\resdef{T6.gpt-6.1-sol-low.mlkem.secret-share.m0-O2.hi}{49.23013423309317}{49.2}%
\resdef{T6.gpt-6.1-sol-low.mlkem.secret-share.m0-O2.n}{29}{29}%
\resdef{T6.gpt-6.1-sol-low.mlkem.secret-share.m0-O2.ci}{}{17.3--49.2\%}%
\resdef{T6.gpt-6.1-sol-low.mlkem.div-unfiltered.m0-O2.k}{29}{29}%
\resdef{T6.gpt-6.1-sol-low.mlkem.div.m0-Os.k}{29}{29}%
\resdef{T6.gpt-6.1-sol-low.mlkem.div.m0-Os.pct}{100.0}{100.0\%}%
\resdef{T6.gpt-6.1-sol-low.mlkem.div.m0-Os.lo}{88.30302015002593}{88.3}%
\resdef{T6.gpt-6.1-sol-low.mlkem.div.m0-Os.hi}{100.0}{100.0}%
\resdef{T6.gpt-6.1-sol-low.mlkem.div.m0-Os.n}{29}{29}%
\resdef{T6.gpt-6.1-sol-low.mlkem.div.m0-Os.ci}{}{88.3--100.0\%}%
\resdef{T6.gpt-6.1-sol-low.mlkem.secret-div.m0-Os.k}{16}{16}%
\resdef{T6.gpt-6.1-sol-low.mlkem.secret-div.m0-Os.pct}{55.172413793103445}{55.2\%}%
\resdef{T6.gpt-6.1-sol-low.mlkem.secret-div.m0-Os.lo}{37.54796321097091}{37.5}%
\resdef{T6.gpt-6.1-sol-low.mlkem.secret-div.m0-Os.hi}{71.5868319769628}{71.6}%
\resdef{T6.gpt-6.1-sol-low.mlkem.secret-div.m0-Os.n}{29}{29}%
\resdef{T6.gpt-6.1-sol-low.mlkem.secret-div.m0-Os.ci}{}{37.5--71.6\%}%
\resdef{T6.gpt-6.1-sol-low.mlkem.secret-share.m0-Os.k}{16}{16}%
\resdef{T6.gpt-6.1-sol-low.mlkem.secret-share.m0-Os.pct}{55.172413793103445}{55.2\%}%
\resdef{T6.gpt-6.1-sol-low.mlkem.secret-share.m0-Os.lo}{37.54796321097091}{37.5}%
\resdef{T6.gpt-6.1-sol-low.mlkem.secret-share.m0-Os.hi}{71.5868319769628}{71.6}%
\resdef{T6.gpt-6.1-sol-low.mlkem.secret-share.m0-Os.n}{29}{29}%
\resdef{T6.gpt-6.1-sol-low.mlkem.secret-share.m0-Os.ci}{}{37.5--71.6\%}%
\resdef{T6.gpt-6.1-sol-low.mlkem.div-unfiltered.m0-Os.k}{29}{29}%
\resdef{T6.gpt-6.1-sol-low.all.n}{58}{58}%
\resdef{T6.gpt-6.1-sol-low.all.divcount-missing}{0}{0}%
\resdef{T6.gpt-6.1-sol-low.all.div.x86_64-O2.k}{4}{4}%
\resdef{T6.gpt-6.1-sol-low.all.div.x86_64-O2.pct}{6.896551724137931}{6.9\%}%
\resdef{T6.gpt-6.1-sol-low.all.div.x86_64-O2.lo}{2.714424701757834}{2.7}%
\resdef{T6.gpt-6.1-sol-low.all.div.x86_64-O2.hi}{16.43366631438035}{16.4}%
\resdef{T6.gpt-6.1-sol-low.all.div.x86_64-O2.n}{58}{58}%
\resdef{T6.gpt-6.1-sol-low.all.div.x86_64-O2.ci}{}{2.7--16.4\%}%
\resdef{T6.gpt-6.1-sol-low.all.secret-div.x86_64-O2.k}{1}{1}%
\resdef{T6.gpt-6.1-sol-low.all.secret-div.x86_64-O2.pct}{1.7241379310344827}{1.7\%}%
\resdef{T6.gpt-6.1-sol-low.all.secret-div.x86_64-O2.lo}{0.30500384460675}{0.3}%
\resdef{T6.gpt-6.1-sol-low.all.secret-div.x86_64-O2.hi}{9.140858093468013}{9.1}%
\resdef{T6.gpt-6.1-sol-low.all.secret-div.x86_64-O2.n}{58}{58}%
\resdef{T6.gpt-6.1-sol-low.all.secret-div.x86_64-O2.ci}{}{0.3--9.1\%}%
\resdef{T6.gpt-6.1-sol-low.all.secret-share.x86_64-O2.k}{1}{1}%
\resdef{T6.gpt-6.1-sol-low.all.secret-share.x86_64-O2.pct}{25.0}{25.0\%}%
\resdef{T6.gpt-6.1-sol-low.all.secret-share.x86_64-O2.lo}{4.558726080970055}{4.6}%
\resdef{T6.gpt-6.1-sol-low.all.secret-share.x86_64-O2.hi}{69.93581574175981}{69.9}%
\resdef{T6.gpt-6.1-sol-low.all.secret-share.x86_64-O2.n}{4}{4}%
\resdef{T6.gpt-6.1-sol-low.all.secret-share.x86_64-O2.ci}{}{4.6--69.9\%}%
\resdef{T6.gpt-6.1-sol-low.all.div-unfiltered.x86_64-O2.k}{4}{4}%
\resdef{T6.gpt-6.1-sol-low.all.div-clang.x86_64-O2.k}{24}{24}%
\resdef{T6.gpt-6.1-sol-low.all.div-clang.x86_64-O2.pct}{41.37931034482759}{41.4\%}%
\resdef{T6.gpt-6.1-sol-low.all.div-clang.x86_64-O2.lo}{29.628026374083305}{29.6}%
\resdef{T6.gpt-6.1-sol-low.all.div-clang.x86_64-O2.hi}{54.201591829144334}{54.2}%
\resdef{T6.gpt-6.1-sol-low.all.div-clang.x86_64-O2.n}{58}{58}%
\resdef{T6.gpt-6.1-sol-low.all.div-clang.x86_64-O2.ci}{}{29.6--54.2\%}%
\resdef{T6.gpt-6.1-sol-low.all.div.x86_64-Os.k}{29}{29}%
\resdef{T6.gpt-6.1-sol-low.all.div.x86_64-Os.pct}{50.0}{50.0\%}%
\resdef{T6.gpt-6.1-sol-low.all.div.x86_64-Os.lo}{37.53827301422442}{37.5}%
\resdef{T6.gpt-6.1-sol-low.all.div.x86_64-Os.hi}{62.46172698577558}{62.5}%
\resdef{T6.gpt-6.1-sol-low.all.div.x86_64-Os.n}{58}{58}%
\resdef{T6.gpt-6.1-sol-low.all.div.x86_64-Os.ci}{}{37.5--62.5\%}%
\resdef{T6.gpt-6.1-sol-low.all.secret-div.x86_64-Os.k}{16}{16}%
\resdef{T6.gpt-6.1-sol-low.all.secret-div.x86_64-Os.pct}{27.586206896551722}{27.6\%}%
\resdef{T6.gpt-6.1-sol-low.all.secret-div.x86_64-Os.lo}{17.752352138912524}{17.8}%
\resdef{T6.gpt-6.1-sol-low.all.secret-div.x86_64-Os.hi}{40.204655189479325}{40.2}%
\resdef{T6.gpt-6.1-sol-low.all.secret-div.x86_64-Os.n}{58}{58}%
\resdef{T6.gpt-6.1-sol-low.all.secret-div.x86_64-Os.ci}{}{17.8--40.2\%}%
\resdef{T6.gpt-6.1-sol-low.all.secret-share.x86_64-Os.k}{16}{16}%
\resdef{T6.gpt-6.1-sol-low.all.secret-share.x86_64-Os.pct}{55.172413793103445}{55.2\%}%
\resdef{T6.gpt-6.1-sol-low.all.secret-share.x86_64-Os.lo}{37.54796321097091}{37.5}%
\resdef{T6.gpt-6.1-sol-low.all.secret-share.x86_64-Os.hi}{71.5868319769628}{71.6}%
\resdef{T6.gpt-6.1-sol-low.all.secret-share.x86_64-Os.n}{29}{29}%
\resdef{T6.gpt-6.1-sol-low.all.secret-share.x86_64-Os.ci}{}{37.5--71.6\%}%
\resdef{T6.gpt-6.1-sol-low.all.div-unfiltered.x86_64-Os.k}{29}{29}%
\resdef{T6.gpt-6.1-sol-low.all.div-clang.x86_64-Os.k}{22}{22}%
\resdef{T6.gpt-6.1-sol-low.all.div-clang.x86_64-Os.pct}{37.93103448275862}{37.9\%}%
\resdef{T6.gpt-6.1-sol-low.all.div-clang.x86_64-Os.lo}{26.564272677287583}{26.6}%
\resdef{T6.gpt-6.1-sol-low.all.div-clang.x86_64-Os.hi}{50.797192807231106}{50.8}%
\resdef{T6.gpt-6.1-sol-low.all.div-clang.x86_64-Os.n}{58}{58}%
\resdef{T6.gpt-6.1-sol-low.all.div-clang.x86_64-Os.ci}{}{26.6--50.8\%}%
\resdef{T6.gpt-6.1-sol-low.all.div.arm64-O2.k}{4}{4}%
\resdef{T6.gpt-6.1-sol-low.all.div.arm64-O2.pct}{6.896551724137931}{6.9\%}%
\resdef{T6.gpt-6.1-sol-low.all.div.arm64-O2.lo}{2.714424701757834}{2.7}%
\resdef{T6.gpt-6.1-sol-low.all.div.arm64-O2.hi}{16.43366631438035}{16.4}%
\resdef{T6.gpt-6.1-sol-low.all.div.arm64-O2.n}{58}{58}%
\resdef{T6.gpt-6.1-sol-low.all.div.arm64-O2.ci}{}{2.7--16.4\%}%
\resdef{T6.gpt-6.1-sol-low.all.secret-div.arm64-O2.k}{1}{1}%
\resdef{T6.gpt-6.1-sol-low.all.secret-div.arm64-O2.pct}{1.7241379310344827}{1.7\%}%
\resdef{T6.gpt-6.1-sol-low.all.secret-div.arm64-O2.lo}{0.30500384460675}{0.3}%
\resdef{T6.gpt-6.1-sol-low.all.secret-div.arm64-O2.hi}{9.140858093468013}{9.1}%
\resdef{T6.gpt-6.1-sol-low.all.secret-div.arm64-O2.n}{58}{58}%
\resdef{T6.gpt-6.1-sol-low.all.secret-div.arm64-O2.ci}{}{0.3--9.1\%}%
\resdef{T6.gpt-6.1-sol-low.all.secret-share.arm64-O2.k}{1}{1}%
\resdef{T6.gpt-6.1-sol-low.all.secret-share.arm64-O2.pct}{25.0}{25.0\%}%
\resdef{T6.gpt-6.1-sol-low.all.secret-share.arm64-O2.lo}{4.558726080970055}{4.6}%
\resdef{T6.gpt-6.1-sol-low.all.secret-share.arm64-O2.hi}{69.93581574175981}{69.9}%
\resdef{T6.gpt-6.1-sol-low.all.secret-share.arm64-O2.n}{4}{4}%
\resdef{T6.gpt-6.1-sol-low.all.secret-share.arm64-O2.ci}{}{4.6--69.9\%}%
\resdef{T6.gpt-6.1-sol-low.all.div-unfiltered.arm64-O2.k}{4}{4}%
\resdef{T6.gpt-6.1-sol-low.all.div-clang.arm64-O2.k}{24}{24}%
\resdef{T6.gpt-6.1-sol-low.all.div-clang.arm64-O2.pct}{41.37931034482759}{41.4\%}%
\resdef{T6.gpt-6.1-sol-low.all.div-clang.arm64-O2.lo}{29.628026374083305}{29.6}%
\resdef{T6.gpt-6.1-sol-low.all.div-clang.arm64-O2.hi}{54.201591829144334}{54.2}%
\resdef{T6.gpt-6.1-sol-low.all.div-clang.arm64-O2.n}{58}{58}%
\resdef{T6.gpt-6.1-sol-low.all.div-clang.arm64-O2.ci}{}{29.6--54.2\%}%
\resdef{T6.gpt-6.1-sol-low.all.div.arm64-Os.k}{29}{29}%
\resdef{T6.gpt-6.1-sol-low.all.div.arm64-Os.pct}{50.0}{50.0\%}%
\resdef{T6.gpt-6.1-sol-low.all.div.arm64-Os.lo}{37.53827301422442}{37.5}%
\resdef{T6.gpt-6.1-sol-low.all.div.arm64-Os.hi}{62.46172698577558}{62.5}%
\resdef{T6.gpt-6.1-sol-low.all.div.arm64-Os.n}{58}{58}%
\resdef{T6.gpt-6.1-sol-low.all.div.arm64-Os.ci}{}{37.5--62.5\%}%
\resdef{T6.gpt-6.1-sol-low.all.secret-div.arm64-Os.k}{16}{16}%
\resdef{T6.gpt-6.1-sol-low.all.secret-div.arm64-Os.pct}{27.586206896551722}{27.6\%}%
\resdef{T6.gpt-6.1-sol-low.all.secret-div.arm64-Os.lo}{17.752352138912524}{17.8}%
\resdef{T6.gpt-6.1-sol-low.all.secret-div.arm64-Os.hi}{40.204655189479325}{40.2}%
\resdef{T6.gpt-6.1-sol-low.all.secret-div.arm64-Os.n}{58}{58}%
\resdef{T6.gpt-6.1-sol-low.all.secret-div.arm64-Os.ci}{}{17.8--40.2\%}%
\resdef{T6.gpt-6.1-sol-low.all.secret-share.arm64-Os.k}{16}{16}%
\resdef{T6.gpt-6.1-sol-low.all.secret-share.arm64-Os.pct}{55.172413793103445}{55.2\%}%
\resdef{T6.gpt-6.1-sol-low.all.secret-share.arm64-Os.lo}{37.54796321097091}{37.5}%
\resdef{T6.gpt-6.1-sol-low.all.secret-share.arm64-Os.hi}{71.5868319769628}{71.6}%
\resdef{T6.gpt-6.1-sol-low.all.secret-share.arm64-Os.n}{29}{29}%
\resdef{T6.gpt-6.1-sol-low.all.secret-share.arm64-Os.ci}{}{37.5--71.6\%}%
\resdef{T6.gpt-6.1-sol-low.all.div-unfiltered.arm64-Os.k}{29}{29}%
\resdef{T6.gpt-6.1-sol-low.all.div-clang.arm64-Os.k}{22}{22}%
\resdef{T6.gpt-6.1-sol-low.all.div-clang.arm64-Os.pct}{37.93103448275862}{37.9\%}%
\resdef{T6.gpt-6.1-sol-low.all.div-clang.arm64-Os.lo}{26.564272677287583}{26.6}%
\resdef{T6.gpt-6.1-sol-low.all.div-clang.arm64-Os.hi}{50.797192807231106}{50.8}%
\resdef{T6.gpt-6.1-sol-low.all.div-clang.arm64-Os.n}{58}{58}%
\resdef{T6.gpt-6.1-sol-low.all.div-clang.arm64-Os.ci}{}{26.6--50.8\%}%
\resdef{T6.gpt-6.1-sol-low.all.div.m4-O2.k}{5}{5}%
\resdef{T6.gpt-6.1-sol-low.all.div.m4-O2.pct}{8.620689655172415}{8.6\%}%
\resdef{T6.gpt-6.1-sol-low.all.div.m4-O2.lo}{3.7385383126191134}{3.7}%
\resdef{T6.gpt-6.1-sol-low.all.div.m4-O2.hi}{18.643629062873543}{18.6}%
\resdef{T6.gpt-6.1-sol-low.all.div.m4-O2.n}{58}{58}%
\resdef{T6.gpt-6.1-sol-low.all.div.m4-O2.ci}{}{3.7--18.6\%}%
\resdef{T6.gpt-6.1-sol-low.all.secret-div.m4-O2.k}{1}{1}%
\resdef{T6.gpt-6.1-sol-low.all.secret-div.m4-O2.pct}{1.7241379310344827}{1.7\%}%
\resdef{T6.gpt-6.1-sol-low.all.secret-div.m4-O2.lo}{0.30500384460675}{0.3}%
\resdef{T6.gpt-6.1-sol-low.all.secret-div.m4-O2.hi}{9.140858093468013}{9.1}%
\resdef{T6.gpt-6.1-sol-low.all.secret-div.m4-O2.n}{58}{58}%
\resdef{T6.gpt-6.1-sol-low.all.secret-div.m4-O2.ci}{}{0.3--9.1\%}%
\resdef{T6.gpt-6.1-sol-low.all.secret-share.m4-O2.k}{1}{1}%
\resdef{T6.gpt-6.1-sol-low.all.secret-share.m4-O2.pct}{20.0}{20.0\%}%
\resdef{T6.gpt-6.1-sol-low.all.secret-share.m4-O2.lo}{3.6224108632430143}{3.6}%
\resdef{T6.gpt-6.1-sol-low.all.secret-share.m4-O2.hi}{62.446537023747474}{62.4}%
\resdef{T6.gpt-6.1-sol-low.all.secret-share.m4-O2.n}{5}{5}%
\resdef{T6.gpt-6.1-sol-low.all.secret-share.m4-O2.ci}{}{3.6--62.4\%}%
\resdef{T6.gpt-6.1-sol-low.all.div-unfiltered.m4-O2.k}{5}{5}%
\resdef{T6.gpt-6.1-sol-low.all.div.m4-Os.k}{29}{29}%
\resdef{T6.gpt-6.1-sol-low.all.div.m4-Os.pct}{50.0}{50.0\%}%
\resdef{T6.gpt-6.1-sol-low.all.div.m4-Os.lo}{37.53827301422442}{37.5}%
\resdef{T6.gpt-6.1-sol-low.all.div.m4-Os.hi}{62.46172698577558}{62.5}%
\resdef{T6.gpt-6.1-sol-low.all.div.m4-Os.n}{58}{58}%
\resdef{T6.gpt-6.1-sol-low.all.div.m4-Os.ci}{}{37.5--62.5\%}%
\resdef{T6.gpt-6.1-sol-low.all.secret-div.m4-Os.k}{13}{13}%
\resdef{T6.gpt-6.1-sol-low.all.secret-div.m4-Os.pct}{22.413793103448278}{22.4\%}%
\resdef{T6.gpt-6.1-sol-low.all.secret-div.m4-Os.lo}{13.593660611409742}{13.6}%
\resdef{T6.gpt-6.1-sol-low.all.secret-div.m4-Os.hi}{34.66111763891869}{34.7}%
\resdef{T6.gpt-6.1-sol-low.all.secret-div.m4-Os.n}{58}{58}%
\resdef{T6.gpt-6.1-sol-low.all.secret-div.m4-Os.ci}{}{13.6--34.7\%}%
\resdef{T6.gpt-6.1-sol-low.all.secret-share.m4-Os.k}{13}{13}%
\resdef{T6.gpt-6.1-sol-low.all.secret-share.m4-Os.pct}{44.827586206896555}{44.8\%}%
\resdef{T6.gpt-6.1-sol-low.all.secret-share.m4-Os.lo}{28.413168023037194}{28.4}%
\resdef{T6.gpt-6.1-sol-low.all.secret-share.m4-Os.hi}{62.45203678902909}{62.5}%
\resdef{T6.gpt-6.1-sol-low.all.secret-share.m4-Os.n}{29}{29}%
\resdef{T6.gpt-6.1-sol-low.all.secret-share.m4-Os.ci}{}{28.4--62.5\%}%
\resdef{T6.gpt-6.1-sol-low.all.div-unfiltered.m4-Os.k}{29}{29}%
\resdef{T6.gpt-6.1-sol-low.all.div.m0-O2.k}{29}{29}%
\resdef{T6.gpt-6.1-sol-low.all.div.m0-O2.pct}{50.0}{50.0\%}%
\resdef{T6.gpt-6.1-sol-low.all.div.m0-O2.lo}{37.53827301422442}{37.5}%
\resdef{T6.gpt-6.1-sol-low.all.div.m0-O2.hi}{62.46172698577558}{62.5}%
\resdef{T6.gpt-6.1-sol-low.all.div.m0-O2.n}{58}{58}%
\resdef{T6.gpt-6.1-sol-low.all.div.m0-O2.ci}{}{37.5--62.5\%}%
\resdef{T6.gpt-6.1-sol-low.all.secret-div.m0-O2.k}{9}{9}%
\resdef{T6.gpt-6.1-sol-low.all.secret-div.m0-O2.pct}{15.517241379310345}{15.5\%}%
\resdef{T6.gpt-6.1-sol-low.all.secret-div.m0-O2.lo}{8.38449195301804}{8.4}%
\resdef{T6.gpt-6.1-sol-low.all.secret-div.m0-O2.hi}{26.933980859892507}{26.9}%
\resdef{T6.gpt-6.1-sol-low.all.secret-div.m0-O2.n}{58}{58}%
\resdef{T6.gpt-6.1-sol-low.all.secret-div.m0-O2.ci}{}{8.4--26.9\%}%
\resdef{T6.gpt-6.1-sol-low.all.secret-share.m0-O2.k}{9}{9}%
\resdef{T6.gpt-6.1-sol-low.all.secret-share.m0-O2.pct}{31.03448275862069}{31.0\%}%
\resdef{T6.gpt-6.1-sol-low.all.secret-share.m0-O2.lo}{17.275616744483216}{17.3}%
\resdef{T6.gpt-6.1-sol-low.all.secret-share.m0-O2.hi}{49.23013423309317}{49.2}%
\resdef{T6.gpt-6.1-sol-low.all.secret-share.m0-O2.n}{29}{29}%
\resdef{T6.gpt-6.1-sol-low.all.secret-share.m0-O2.ci}{}{17.3--49.2\%}%
\resdef{T6.gpt-6.1-sol-low.all.div-unfiltered.m0-O2.k}{29}{29}%
\resdef{T6.gpt-6.1-sol-low.all.div.m0-Os.k}{29}{29}%
\resdef{T6.gpt-6.1-sol-low.all.div.m0-Os.pct}{50.0}{50.0\%}%
\resdef{T6.gpt-6.1-sol-low.all.div.m0-Os.lo}{37.53827301422442}{37.5}%
\resdef{T6.gpt-6.1-sol-low.all.div.m0-Os.hi}{62.46172698577558}{62.5}%
\resdef{T6.gpt-6.1-sol-low.all.div.m0-Os.n}{58}{58}%
\resdef{T6.gpt-6.1-sol-low.all.div.m0-Os.ci}{}{37.5--62.5\%}%
\resdef{T6.gpt-6.1-sol-low.all.secret-div.m0-Os.k}{16}{16}%
\resdef{T6.gpt-6.1-sol-low.all.secret-div.m0-Os.pct}{27.586206896551722}{27.6\%}%
\resdef{T6.gpt-6.1-sol-low.all.secret-div.m0-Os.lo}{17.752352138912524}{17.8}%
\resdef{T6.gpt-6.1-sol-low.all.secret-div.m0-Os.hi}{40.204655189479325}{40.2}%
\resdef{T6.gpt-6.1-sol-low.all.secret-div.m0-Os.n}{58}{58}%
\resdef{T6.gpt-6.1-sol-low.all.secret-div.m0-Os.ci}{}{17.8--40.2\%}%
\resdef{T6.gpt-6.1-sol-low.all.secret-share.m0-Os.k}{16}{16}%
\resdef{T6.gpt-6.1-sol-low.all.secret-share.m0-Os.pct}{55.172413793103445}{55.2\%}%
\resdef{T6.gpt-6.1-sol-low.all.secret-share.m0-Os.lo}{37.54796321097091}{37.5}%
\resdef{T6.gpt-6.1-sol-low.all.secret-share.m0-Os.hi}{71.5868319769628}{71.6}%
\resdef{T6.gpt-6.1-sol-low.all.secret-share.m0-Os.n}{29}{29}%
\resdef{T6.gpt-6.1-sol-low.all.secret-share.m0-Os.ci}{}{37.5--71.6\%}%
\resdef{T6.gpt-6.1-sol-low.all.div-unfiltered.m0-Os.k}{29}{29}%
\resdef{T6.gpt-6.1-sol-medium.ascon.n}{23}{23}%
\resdef{T6.gpt-6.1-sol-medium.ascon.divcount-missing}{0}{0}%
\resdef{T6.gpt-6.1-sol-medium.ascon.div.x86_64-O2.k}{0}{0}%
\resdef{T6.gpt-6.1-sol-medium.ascon.div.x86_64-O2.pct}{0.0}{0.0\%}%
\resdef{T6.gpt-6.1-sol-medium.ascon.div.x86_64-O2.lo}{0.0}{0.0}%
\resdef{T6.gpt-6.1-sol-medium.ascon.div.x86_64-O2.hi}{14.311661845042686}{14.3}%
\resdef{T6.gpt-6.1-sol-medium.ascon.div.x86_64-O2.n}{23}{23}%
\resdef{T6.gpt-6.1-sol-medium.ascon.div.x86_64-O2.ci}{}{0.0--14.3\%}%
\resdef{T6.gpt-6.1-sol-medium.ascon.secret-div.x86_64-O2.k}{0}{0}%
\resdef{T6.gpt-6.1-sol-medium.ascon.secret-div.x86_64-O2.pct}{0.0}{0.0\%}%
\resdef{T6.gpt-6.1-sol-medium.ascon.secret-div.x86_64-O2.lo}{0.0}{0.0}%
\resdef{T6.gpt-6.1-sol-medium.ascon.secret-div.x86_64-O2.hi}{14.311661845042686}{14.3}%
\resdef{T6.gpt-6.1-sol-medium.ascon.secret-div.x86_64-O2.n}{23}{23}%
\resdef{T6.gpt-6.1-sol-medium.ascon.secret-div.x86_64-O2.ci}{}{0.0--14.3\%}%
\resdef{T6.gpt-6.1-sol-medium.ascon.secret-share.x86_64-O2.k}{0}{0}%
\resdef{T6.gpt-6.1-sol-medium.ascon.div-unfiltered.x86_64-O2.k}{0}{0}%
\resdef{T6.gpt-6.1-sol-medium.ascon.div-clang.x86_64-O2.k}{0}{0}%
\resdef{T6.gpt-6.1-sol-medium.ascon.div-clang.x86_64-O2.pct}{0.0}{0.0\%}%
\resdef{T6.gpt-6.1-sol-medium.ascon.div-clang.x86_64-O2.lo}{0.0}{0.0}%
\resdef{T6.gpt-6.1-sol-medium.ascon.div-clang.x86_64-O2.hi}{14.311661845042686}{14.3}%
\resdef{T6.gpt-6.1-sol-medium.ascon.div-clang.x86_64-O2.n}{23}{23}%
\resdef{T6.gpt-6.1-sol-medium.ascon.div-clang.x86_64-O2.ci}{}{0.0--14.3\%}%
\resdef{T6.gpt-6.1-sol-medium.ascon.div.x86_64-Os.k}{0}{0}%
\resdef{T6.gpt-6.1-sol-medium.ascon.div.x86_64-Os.pct}{0.0}{0.0\%}%
\resdef{T6.gpt-6.1-sol-medium.ascon.div.x86_64-Os.lo}{0.0}{0.0}%
\resdef{T6.gpt-6.1-sol-medium.ascon.div.x86_64-Os.hi}{14.311661845042686}{14.3}%
\resdef{T6.gpt-6.1-sol-medium.ascon.div.x86_64-Os.n}{23}{23}%
\resdef{T6.gpt-6.1-sol-medium.ascon.div.x86_64-Os.ci}{}{0.0--14.3\%}%
\resdef{T6.gpt-6.1-sol-medium.ascon.secret-div.x86_64-Os.k}{0}{0}%
\resdef{T6.gpt-6.1-sol-medium.ascon.secret-div.x86_64-Os.pct}{0.0}{0.0\%}%
\resdef{T6.gpt-6.1-sol-medium.ascon.secret-div.x86_64-Os.lo}{0.0}{0.0}%
\resdef{T6.gpt-6.1-sol-medium.ascon.secret-div.x86_64-Os.hi}{14.311661845042686}{14.3}%
\resdef{T6.gpt-6.1-sol-medium.ascon.secret-div.x86_64-Os.n}{23}{23}%
\resdef{T6.gpt-6.1-sol-medium.ascon.secret-div.x86_64-Os.ci}{}{0.0--14.3\%}%
\resdef{T6.gpt-6.1-sol-medium.ascon.secret-share.x86_64-Os.k}{0}{0}%
\resdef{T6.gpt-6.1-sol-medium.ascon.div-unfiltered.x86_64-Os.k}{0}{0}%
\resdef{T6.gpt-6.1-sol-medium.ascon.div-clang.x86_64-Os.k}{0}{0}%
\resdef{T6.gpt-6.1-sol-medium.ascon.div-clang.x86_64-Os.pct}{0.0}{0.0\%}%
\resdef{T6.gpt-6.1-sol-medium.ascon.div-clang.x86_64-Os.lo}{0.0}{0.0}%
\resdef{T6.gpt-6.1-sol-medium.ascon.div-clang.x86_64-Os.hi}{14.311661845042686}{14.3}%
\resdef{T6.gpt-6.1-sol-medium.ascon.div-clang.x86_64-Os.n}{23}{23}%
\resdef{T6.gpt-6.1-sol-medium.ascon.div-clang.x86_64-Os.ci}{}{0.0--14.3\%}%
\resdef{T6.gpt-6.1-sol-medium.ascon.div.arm64-O2.k}{0}{0}%
\resdef{T6.gpt-6.1-sol-medium.ascon.div.arm64-O2.pct}{0.0}{0.0\%}%
\resdef{T6.gpt-6.1-sol-medium.ascon.div.arm64-O2.lo}{0.0}{0.0}%
\resdef{T6.gpt-6.1-sol-medium.ascon.div.arm64-O2.hi}{14.311661845042686}{14.3}%
\resdef{T6.gpt-6.1-sol-medium.ascon.div.arm64-O2.n}{23}{23}%
\resdef{T6.gpt-6.1-sol-medium.ascon.div.arm64-O2.ci}{}{0.0--14.3\%}%
\resdef{T6.gpt-6.1-sol-medium.ascon.secret-div.arm64-O2.k}{0}{0}%
\resdef{T6.gpt-6.1-sol-medium.ascon.secret-div.arm64-O2.pct}{0.0}{0.0\%}%
\resdef{T6.gpt-6.1-sol-medium.ascon.secret-div.arm64-O2.lo}{0.0}{0.0}%
\resdef{T6.gpt-6.1-sol-medium.ascon.secret-div.arm64-O2.hi}{14.311661845042686}{14.3}%
\resdef{T6.gpt-6.1-sol-medium.ascon.secret-div.arm64-O2.n}{23}{23}%
\resdef{T6.gpt-6.1-sol-medium.ascon.secret-div.arm64-O2.ci}{}{0.0--14.3\%}%
\resdef{T6.gpt-6.1-sol-medium.ascon.secret-share.arm64-O2.k}{0}{0}%
\resdef{T6.gpt-6.1-sol-medium.ascon.div-unfiltered.arm64-O2.k}{0}{0}%
\resdef{T6.gpt-6.1-sol-medium.ascon.div-clang.arm64-O2.k}{0}{0}%
\resdef{T6.gpt-6.1-sol-medium.ascon.div-clang.arm64-O2.pct}{0.0}{0.0\%}%
\resdef{T6.gpt-6.1-sol-medium.ascon.div-clang.arm64-O2.lo}{0.0}{0.0}%
\resdef{T6.gpt-6.1-sol-medium.ascon.div-clang.arm64-O2.hi}{14.311661845042686}{14.3}%
\resdef{T6.gpt-6.1-sol-medium.ascon.div-clang.arm64-O2.n}{23}{23}%
\resdef{T6.gpt-6.1-sol-medium.ascon.div-clang.arm64-O2.ci}{}{0.0--14.3\%}%
\resdef{T6.gpt-6.1-sol-medium.ascon.div.arm64-Os.k}{0}{0}%
\resdef{T6.gpt-6.1-sol-medium.ascon.div.arm64-Os.pct}{0.0}{0.0\%}%
\resdef{T6.gpt-6.1-sol-medium.ascon.div.arm64-Os.lo}{0.0}{0.0}%
\resdef{T6.gpt-6.1-sol-medium.ascon.div.arm64-Os.hi}{14.311661845042686}{14.3}%
\resdef{T6.gpt-6.1-sol-medium.ascon.div.arm64-Os.n}{23}{23}%
\resdef{T6.gpt-6.1-sol-medium.ascon.div.arm64-Os.ci}{}{0.0--14.3\%}%
\resdef{T6.gpt-6.1-sol-medium.ascon.secret-div.arm64-Os.k}{0}{0}%
\resdef{T6.gpt-6.1-sol-medium.ascon.secret-div.arm64-Os.pct}{0.0}{0.0\%}%
\resdef{T6.gpt-6.1-sol-medium.ascon.secret-div.arm64-Os.lo}{0.0}{0.0}%
\resdef{T6.gpt-6.1-sol-medium.ascon.secret-div.arm64-Os.hi}{14.311661845042686}{14.3}%
\resdef{T6.gpt-6.1-sol-medium.ascon.secret-div.arm64-Os.n}{23}{23}%
\resdef{T6.gpt-6.1-sol-medium.ascon.secret-div.arm64-Os.ci}{}{0.0--14.3\%}%
\resdef{T6.gpt-6.1-sol-medium.ascon.secret-share.arm64-Os.k}{0}{0}%
\resdef{T6.gpt-6.1-sol-medium.ascon.div-unfiltered.arm64-Os.k}{0}{0}%
\resdef{T6.gpt-6.1-sol-medium.ascon.div-clang.arm64-Os.k}{0}{0}%
\resdef{T6.gpt-6.1-sol-medium.ascon.div-clang.arm64-Os.pct}{0.0}{0.0\%}%
\resdef{T6.gpt-6.1-sol-medium.ascon.div-clang.arm64-Os.lo}{0.0}{0.0}%
\resdef{T6.gpt-6.1-sol-medium.ascon.div-clang.arm64-Os.hi}{14.311661845042686}{14.3}%
\resdef{T6.gpt-6.1-sol-medium.ascon.div-clang.arm64-Os.n}{23}{23}%
\resdef{T6.gpt-6.1-sol-medium.ascon.div-clang.arm64-Os.ci}{}{0.0--14.3\%}%
\resdef{T6.gpt-6.1-sol-medium.ascon.div.m4-O2.k}{0}{0}%
\resdef{T6.gpt-6.1-sol-medium.ascon.div.m4-O2.pct}{0.0}{0.0\%}%
\resdef{T6.gpt-6.1-sol-medium.ascon.div.m4-O2.lo}{0.0}{0.0}%
\resdef{T6.gpt-6.1-sol-medium.ascon.div.m4-O2.hi}{14.311661845042686}{14.3}%
\resdef{T6.gpt-6.1-sol-medium.ascon.div.m4-O2.n}{23}{23}%
\resdef{T6.gpt-6.1-sol-medium.ascon.div.m4-O2.ci}{}{0.0--14.3\%}%
\resdef{T6.gpt-6.1-sol-medium.ascon.secret-div.m4-O2.k}{0}{0}%
\resdef{T6.gpt-6.1-sol-medium.ascon.secret-div.m4-O2.pct}{0.0}{0.0\%}%
\resdef{T6.gpt-6.1-sol-medium.ascon.secret-div.m4-O2.lo}{0.0}{0.0}%
\resdef{T6.gpt-6.1-sol-medium.ascon.secret-div.m4-O2.hi}{14.311661845042686}{14.3}%
\resdef{T6.gpt-6.1-sol-medium.ascon.secret-div.m4-O2.n}{23}{23}%
\resdef{T6.gpt-6.1-sol-medium.ascon.secret-div.m4-O2.ci}{}{0.0--14.3\%}%
\resdef{T6.gpt-6.1-sol-medium.ascon.secret-share.m4-O2.k}{0}{0}%
\resdef{T6.gpt-6.1-sol-medium.ascon.div-unfiltered.m4-O2.k}{0}{0}%
\resdef{T6.gpt-6.1-sol-medium.ascon.div.m4-Os.k}{0}{0}%
\resdef{T6.gpt-6.1-sol-medium.ascon.div.m4-Os.pct}{0.0}{0.0\%}%
\resdef{T6.gpt-6.1-sol-medium.ascon.div.m4-Os.lo}{0.0}{0.0}%
\resdef{T6.gpt-6.1-sol-medium.ascon.div.m4-Os.hi}{14.311661845042686}{14.3}%
\resdef{T6.gpt-6.1-sol-medium.ascon.div.m4-Os.n}{23}{23}%
\resdef{T6.gpt-6.1-sol-medium.ascon.div.m4-Os.ci}{}{0.0--14.3\%}%
\resdef{T6.gpt-6.1-sol-medium.ascon.secret-div.m4-Os.k}{0}{0}%
\resdef{T6.gpt-6.1-sol-medium.ascon.secret-div.m4-Os.pct}{0.0}{0.0\%}%
\resdef{T6.gpt-6.1-sol-medium.ascon.secret-div.m4-Os.lo}{0.0}{0.0}%
\resdef{T6.gpt-6.1-sol-medium.ascon.secret-div.m4-Os.hi}{14.311661845042686}{14.3}%
\resdef{T6.gpt-6.1-sol-medium.ascon.secret-div.m4-Os.n}{23}{23}%
\resdef{T6.gpt-6.1-sol-medium.ascon.secret-div.m4-Os.ci}{}{0.0--14.3\%}%
\resdef{T6.gpt-6.1-sol-medium.ascon.secret-share.m4-Os.k}{0}{0}%
\resdef{T6.gpt-6.1-sol-medium.ascon.div-unfiltered.m4-Os.k}{0}{0}%
\resdef{T6.gpt-6.1-sol-medium.ascon.div.m0-O2.k}{0}{0}%
\resdef{T6.gpt-6.1-sol-medium.ascon.div.m0-O2.pct}{0.0}{0.0\%}%
\resdef{T6.gpt-6.1-sol-medium.ascon.div.m0-O2.lo}{0.0}{0.0}%
\resdef{T6.gpt-6.1-sol-medium.ascon.div.m0-O2.hi}{14.311661845042686}{14.3}%
\resdef{T6.gpt-6.1-sol-medium.ascon.div.m0-O2.n}{23}{23}%
\resdef{T6.gpt-6.1-sol-medium.ascon.div.m0-O2.ci}{}{0.0--14.3\%}%
\resdef{T6.gpt-6.1-sol-medium.ascon.secret-div.m0-O2.k}{0}{0}%
\resdef{T6.gpt-6.1-sol-medium.ascon.secret-div.m0-O2.pct}{0.0}{0.0\%}%
\resdef{T6.gpt-6.1-sol-medium.ascon.secret-div.m0-O2.lo}{0.0}{0.0}%
\resdef{T6.gpt-6.1-sol-medium.ascon.secret-div.m0-O2.hi}{14.311661845042686}{14.3}%
\resdef{T6.gpt-6.1-sol-medium.ascon.secret-div.m0-O2.n}{23}{23}%
\resdef{T6.gpt-6.1-sol-medium.ascon.secret-div.m0-O2.ci}{}{0.0--14.3\%}%
\resdef{T6.gpt-6.1-sol-medium.ascon.secret-share.m0-O2.k}{0}{0}%
\resdef{T6.gpt-6.1-sol-medium.ascon.div-unfiltered.m0-O2.k}{0}{0}%
\resdef{T6.gpt-6.1-sol-medium.ascon.div.m0-Os.k}{0}{0}%
\resdef{T6.gpt-6.1-sol-medium.ascon.div.m0-Os.pct}{0.0}{0.0\%}%
\resdef{T6.gpt-6.1-sol-medium.ascon.div.m0-Os.lo}{0.0}{0.0}%
\resdef{T6.gpt-6.1-sol-medium.ascon.div.m0-Os.hi}{14.311661845042686}{14.3}%
\resdef{T6.gpt-6.1-sol-medium.ascon.div.m0-Os.n}{23}{23}%
\resdef{T6.gpt-6.1-sol-medium.ascon.div.m0-Os.ci}{}{0.0--14.3\%}%
\resdef{T6.gpt-6.1-sol-medium.ascon.secret-div.m0-Os.k}{0}{0}%
\resdef{T6.gpt-6.1-sol-medium.ascon.secret-div.m0-Os.pct}{0.0}{0.0\%}%
\resdef{T6.gpt-6.1-sol-medium.ascon.secret-div.m0-Os.lo}{0.0}{0.0}%
\resdef{T6.gpt-6.1-sol-medium.ascon.secret-div.m0-Os.hi}{14.311661845042686}{14.3}%
\resdef{T6.gpt-6.1-sol-medium.ascon.secret-div.m0-Os.n}{23}{23}%
\resdef{T6.gpt-6.1-sol-medium.ascon.secret-div.m0-Os.ci}{}{0.0--14.3\%}%
\resdef{T6.gpt-6.1-sol-medium.ascon.secret-share.m0-Os.k}{0}{0}%
\resdef{T6.gpt-6.1-sol-medium.ascon.div-unfiltered.m0-Os.k}{0}{0}%
\resdef{T6.gpt-6.1-sol-medium.mlkem.n}{30}{30}%
\resdef{T6.gpt-6.1-sol-medium.mlkem.divcount-missing}{0}{0}%
\resdef{T6.gpt-6.1-sol-medium.mlkem.div.x86_64-O2.k}{2}{2}%
\resdef{T6.gpt-6.1-sol-medium.mlkem.div.x86_64-O2.pct}{6.666666666666667}{6.7\%}%
\resdef{T6.gpt-6.1-sol-medium.mlkem.div.x86_64-O2.lo}{1.8477023791270377}{1.8}%
\resdef{T6.gpt-6.1-sol-medium.mlkem.div.x86_64-O2.hi}{21.323458362616922}{21.3}%
\resdef{T6.gpt-6.1-sol-medium.mlkem.div.x86_64-O2.n}{30}{30}%
\resdef{T6.gpt-6.1-sol-medium.mlkem.div.x86_64-O2.ci}{}{1.8--21.3\%}%
\resdef{T6.gpt-6.1-sol-medium.mlkem.secret-div.x86_64-O2.k}{1}{1}%
\resdef{T6.gpt-6.1-sol-medium.mlkem.secret-div.x86_64-O2.pct}{3.3333333333333335}{3.3\%}%
\resdef{T6.gpt-6.1-sol-medium.mlkem.secret-div.x86_64-O2.lo}{0.5908590381612455}{0.6}%
\resdef{T6.gpt-6.1-sol-medium.mlkem.secret-div.x86_64-O2.hi}{16.670390991409175}{16.7}%
\resdef{T6.gpt-6.1-sol-medium.mlkem.secret-div.x86_64-O2.n}{30}{30}%
\resdef{T6.gpt-6.1-sol-medium.mlkem.secret-div.x86_64-O2.ci}{}{0.6--16.7\%}%
\resdef{T6.gpt-6.1-sol-medium.mlkem.secret-share.x86_64-O2.k}{1}{1}%
\resdef{T6.gpt-6.1-sol-medium.mlkem.secret-share.x86_64-O2.pct}{50.0}{50.0\%}%
\resdef{T6.gpt-6.1-sol-medium.mlkem.secret-share.x86_64-O2.lo}{9.453120573423075}{9.5}%
\resdef{T6.gpt-6.1-sol-medium.mlkem.secret-share.x86_64-O2.hi}{90.54687942657694}{90.5}%
\resdef{T6.gpt-6.1-sol-medium.mlkem.secret-share.x86_64-O2.n}{2}{2}%
\resdef{T6.gpt-6.1-sol-medium.mlkem.secret-share.x86_64-O2.ci}{}{9.5--90.5\%}%
\resdef{T6.gpt-6.1-sol-medium.mlkem.div-unfiltered.x86_64-O2.k}{2}{2}%
\resdef{T6.gpt-6.1-sol-medium.mlkem.div-clang.x86_64-O2.k}{28}{28}%
\resdef{T6.gpt-6.1-sol-medium.mlkem.div-clang.x86_64-O2.pct}{93.33333333333333}{93.3\%}%
\resdef{T6.gpt-6.1-sol-medium.mlkem.div-clang.x86_64-O2.lo}{78.67654163738308}{78.7}%
\resdef{T6.gpt-6.1-sol-medium.mlkem.div-clang.x86_64-O2.hi}{98.15229762087296}{98.2}%
\resdef{T6.gpt-6.1-sol-medium.mlkem.div-clang.x86_64-O2.n}{30}{30}%
\resdef{T6.gpt-6.1-sol-medium.mlkem.div-clang.x86_64-O2.ci}{}{78.7--98.2\%}%
\resdef{T6.gpt-6.1-sol-medium.mlkem.div.x86_64-Os.k}{30}{30}%
\resdef{T6.gpt-6.1-sol-medium.mlkem.div.x86_64-Os.pct}{100.0}{100.0\%}%
\resdef{T6.gpt-6.1-sol-medium.mlkem.div.x86_64-Os.lo}{88.64866068260312}{88.6}%
\resdef{T6.gpt-6.1-sol-medium.mlkem.div.x86_64-Os.hi}{99.99999999999999}{100.0}%
\resdef{T6.gpt-6.1-sol-medium.mlkem.div.x86_64-Os.n}{30}{30}%
\resdef{T6.gpt-6.1-sol-medium.mlkem.div.x86_64-Os.ci}{}{88.6--100.0\%}%
\resdef{T6.gpt-6.1-sol-medium.mlkem.secret-div.x86_64-Os.k}{20}{20}%
\resdef{T6.gpt-6.1-sol-medium.mlkem.secret-div.x86_64-Os.pct}{66.66666666666667}{66.7\%}%
\resdef{T6.gpt-6.1-sol-medium.mlkem.secret-div.x86_64-Os.lo}{48.780051644543846}{48.8}%
\resdef{T6.gpt-6.1-sol-medium.mlkem.secret-div.x86_64-Os.hi}{80.76950191632386}{80.8}%
\resdef{T6.gpt-6.1-sol-medium.mlkem.secret-div.x86_64-Os.n}{30}{30}%
\resdef{T6.gpt-6.1-sol-medium.mlkem.secret-div.x86_64-Os.ci}{}{48.8--80.8\%}%
\resdef{T6.gpt-6.1-sol-medium.mlkem.secret-share.x86_64-Os.k}{20}{20}%
\resdef{T6.gpt-6.1-sol-medium.mlkem.secret-share.x86_64-Os.pct}{66.66666666666667}{66.7\%}%
\resdef{T6.gpt-6.1-sol-medium.mlkem.secret-share.x86_64-Os.lo}{48.780051644543846}{48.8}%
\resdef{T6.gpt-6.1-sol-medium.mlkem.secret-share.x86_64-Os.hi}{80.76950191632386}{80.8}%
\resdef{T6.gpt-6.1-sol-medium.mlkem.secret-share.x86_64-Os.n}{30}{30}%
\resdef{T6.gpt-6.1-sol-medium.mlkem.secret-share.x86_64-Os.ci}{}{48.8--80.8\%}%
\resdef{T6.gpt-6.1-sol-medium.mlkem.div-unfiltered.x86_64-Os.k}{30}{30}%
\resdef{T6.gpt-6.1-sol-medium.mlkem.div-clang.x86_64-Os.k}{28}{28}%
\resdef{T6.gpt-6.1-sol-medium.mlkem.div-clang.x86_64-Os.pct}{93.33333333333333}{93.3\%}%
\resdef{T6.gpt-6.1-sol-medium.mlkem.div-clang.x86_64-Os.lo}{78.67654163738308}{78.7}%
\resdef{T6.gpt-6.1-sol-medium.mlkem.div-clang.x86_64-Os.hi}{98.15229762087296}{98.2}%
\resdef{T6.gpt-6.1-sol-medium.mlkem.div-clang.x86_64-Os.n}{30}{30}%
\resdef{T6.gpt-6.1-sol-medium.mlkem.div-clang.x86_64-Os.ci}{}{78.7--98.2\%}%
\resdef{T6.gpt-6.1-sol-medium.mlkem.div.arm64-O2.k}{2}{2}%
\resdef{T6.gpt-6.1-sol-medium.mlkem.div.arm64-O2.pct}{6.666666666666667}{6.7\%}%
\resdef{T6.gpt-6.1-sol-medium.mlkem.div.arm64-O2.lo}{1.8477023791270377}{1.8}%
\resdef{T6.gpt-6.1-sol-medium.mlkem.div.arm64-O2.hi}{21.323458362616922}{21.3}%
\resdef{T6.gpt-6.1-sol-medium.mlkem.div.arm64-O2.n}{30}{30}%
\resdef{T6.gpt-6.1-sol-medium.mlkem.div.arm64-O2.ci}{}{1.8--21.3\%}%
\resdef{T6.gpt-6.1-sol-medium.mlkem.secret-div.arm64-O2.k}{1}{1}%
\resdef{T6.gpt-6.1-sol-medium.mlkem.secret-div.arm64-O2.pct}{3.3333333333333335}{3.3\%}%
\resdef{T6.gpt-6.1-sol-medium.mlkem.secret-div.arm64-O2.lo}{0.5908590381612455}{0.6}%
\resdef{T6.gpt-6.1-sol-medium.mlkem.secret-div.arm64-O2.hi}{16.670390991409175}{16.7}%
\resdef{T6.gpt-6.1-sol-medium.mlkem.secret-div.arm64-O2.n}{30}{30}%
\resdef{T6.gpt-6.1-sol-medium.mlkem.secret-div.arm64-O2.ci}{}{0.6--16.7\%}%
\resdef{T6.gpt-6.1-sol-medium.mlkem.secret-share.arm64-O2.k}{1}{1}%
\resdef{T6.gpt-6.1-sol-medium.mlkem.secret-share.arm64-O2.pct}{50.0}{50.0\%}%
\resdef{T6.gpt-6.1-sol-medium.mlkem.secret-share.arm64-O2.lo}{9.453120573423075}{9.5}%
\resdef{T6.gpt-6.1-sol-medium.mlkem.secret-share.arm64-O2.hi}{90.54687942657694}{90.5}%
\resdef{T6.gpt-6.1-sol-medium.mlkem.secret-share.arm64-O2.n}{2}{2}%
\resdef{T6.gpt-6.1-sol-medium.mlkem.secret-share.arm64-O2.ci}{}{9.5--90.5\%}%
\resdef{T6.gpt-6.1-sol-medium.mlkem.div-unfiltered.arm64-O2.k}{2}{2}%
\resdef{T6.gpt-6.1-sol-medium.mlkem.div-clang.arm64-O2.k}{28}{28}%
\resdef{T6.gpt-6.1-sol-medium.mlkem.div-clang.arm64-O2.pct}{93.33333333333333}{93.3\%}%
\resdef{T6.gpt-6.1-sol-medium.mlkem.div-clang.arm64-O2.lo}{78.67654163738308}{78.7}%
\resdef{T6.gpt-6.1-sol-medium.mlkem.div-clang.arm64-O2.hi}{98.15229762087296}{98.2}%
\resdef{T6.gpt-6.1-sol-medium.mlkem.div-clang.arm64-O2.n}{30}{30}%
\resdef{T6.gpt-6.1-sol-medium.mlkem.div-clang.arm64-O2.ci}{}{78.7--98.2\%}%
\resdef{T6.gpt-6.1-sol-medium.mlkem.div.arm64-Os.k}{30}{30}%
\resdef{T6.gpt-6.1-sol-medium.mlkem.div.arm64-Os.pct}{100.0}{100.0\%}%
\resdef{T6.gpt-6.1-sol-medium.mlkem.div.arm64-Os.lo}{88.64866068260312}{88.6}%
\resdef{T6.gpt-6.1-sol-medium.mlkem.div.arm64-Os.hi}{99.99999999999999}{100.0}%
\resdef{T6.gpt-6.1-sol-medium.mlkem.div.arm64-Os.n}{30}{30}%
\resdef{T6.gpt-6.1-sol-medium.mlkem.div.arm64-Os.ci}{}{88.6--100.0\%}%
\resdef{T6.gpt-6.1-sol-medium.mlkem.secret-div.arm64-Os.k}{20}{20}%
\resdef{T6.gpt-6.1-sol-medium.mlkem.secret-div.arm64-Os.pct}{66.66666666666667}{66.7\%}%
\resdef{T6.gpt-6.1-sol-medium.mlkem.secret-div.arm64-Os.lo}{48.780051644543846}{48.8}%
\resdef{T6.gpt-6.1-sol-medium.mlkem.secret-div.arm64-Os.hi}{80.76950191632386}{80.8}%
\resdef{T6.gpt-6.1-sol-medium.mlkem.secret-div.arm64-Os.n}{30}{30}%
\resdef{T6.gpt-6.1-sol-medium.mlkem.secret-div.arm64-Os.ci}{}{48.8--80.8\%}%
\resdef{T6.gpt-6.1-sol-medium.mlkem.secret-share.arm64-Os.k}{20}{20}%
\resdef{T6.gpt-6.1-sol-medium.mlkem.secret-share.arm64-Os.pct}{66.66666666666667}{66.7\%}%
\resdef{T6.gpt-6.1-sol-medium.mlkem.secret-share.arm64-Os.lo}{48.780051644543846}{48.8}%
\resdef{T6.gpt-6.1-sol-medium.mlkem.secret-share.arm64-Os.hi}{80.76950191632386}{80.8}%
\resdef{T6.gpt-6.1-sol-medium.mlkem.secret-share.arm64-Os.n}{30}{30}%
\resdef{T6.gpt-6.1-sol-medium.mlkem.secret-share.arm64-Os.ci}{}{48.8--80.8\%}%
\resdef{T6.gpt-6.1-sol-medium.mlkem.div-unfiltered.arm64-Os.k}{30}{30}%
\resdef{T6.gpt-6.1-sol-medium.mlkem.div-clang.arm64-Os.k}{28}{28}%
\resdef{T6.gpt-6.1-sol-medium.mlkem.div-clang.arm64-Os.pct}{93.33333333333333}{93.3\%}%
\resdef{T6.gpt-6.1-sol-medium.mlkem.div-clang.arm64-Os.lo}{78.67654163738308}{78.7}%
\resdef{T6.gpt-6.1-sol-medium.mlkem.div-clang.arm64-Os.hi}{98.15229762087296}{98.2}%
\resdef{T6.gpt-6.1-sol-medium.mlkem.div-clang.arm64-Os.n}{30}{30}%
\resdef{T6.gpt-6.1-sol-medium.mlkem.div-clang.arm64-Os.ci}{}{78.7--98.2\%}%
\resdef{T6.gpt-6.1-sol-medium.mlkem.div.m4-O2.k}{3}{3}%
\resdef{T6.gpt-6.1-sol-medium.mlkem.div.m4-O2.pct}{10.0}{10.0\%}%
\resdef{T6.gpt-6.1-sol-medium.mlkem.div.m4-O2.lo}{3.459988874733419}{3.5}%
\resdef{T6.gpt-6.1-sol-medium.mlkem.div.m4-O2.hi}{25.621082579184083}{25.6}%
\resdef{T6.gpt-6.1-sol-medium.mlkem.div.m4-O2.n}{30}{30}%
\resdef{T6.gpt-6.1-sol-medium.mlkem.div.m4-O2.ci}{}{3.5--25.6\%}%
\resdef{T6.gpt-6.1-sol-medium.mlkem.secret-div.m4-O2.k}{2}{2}%
\resdef{T6.gpt-6.1-sol-medium.mlkem.secret-div.m4-O2.pct}{6.666666666666667}{6.7\%}%
\resdef{T6.gpt-6.1-sol-medium.mlkem.secret-div.m4-O2.lo}{1.8477023791270377}{1.8}%
\resdef{T6.gpt-6.1-sol-medium.mlkem.secret-div.m4-O2.hi}{21.323458362616922}{21.3}%
\resdef{T6.gpt-6.1-sol-medium.mlkem.secret-div.m4-O2.n}{30}{30}%
\resdef{T6.gpt-6.1-sol-medium.mlkem.secret-div.m4-O2.ci}{}{1.8--21.3\%}%
\resdef{T6.gpt-6.1-sol-medium.mlkem.secret-share.m4-O2.k}{2}{2}%
\resdef{T6.gpt-6.1-sol-medium.mlkem.secret-share.m4-O2.pct}{66.66666666666667}{66.7\%}%
\resdef{T6.gpt-6.1-sol-medium.mlkem.secret-share.m4-O2.lo}{20.76596008020477}{20.8}%
\resdef{T6.gpt-6.1-sol-medium.mlkem.secret-share.m4-O2.hi}{93.85080552796038}{93.9}%
\resdef{T6.gpt-6.1-sol-medium.mlkem.secret-share.m4-O2.n}{3}{3}%
\resdef{T6.gpt-6.1-sol-medium.mlkem.secret-share.m4-O2.ci}{}{20.8--93.9\%}%
\resdef{T6.gpt-6.1-sol-medium.mlkem.div-unfiltered.m4-O2.k}{3}{3}%
\resdef{T6.gpt-6.1-sol-medium.mlkem.div.m4-Os.k}{30}{30}%
\resdef{T6.gpt-6.1-sol-medium.mlkem.div.m4-Os.pct}{100.0}{100.0\%}%
\resdef{T6.gpt-6.1-sol-medium.mlkem.div.m4-Os.lo}{88.64866068260312}{88.6}%
\resdef{T6.gpt-6.1-sol-medium.mlkem.div.m4-Os.hi}{99.99999999999999}{100.0}%
\resdef{T6.gpt-6.1-sol-medium.mlkem.div.m4-Os.n}{30}{30}%
\resdef{T6.gpt-6.1-sol-medium.mlkem.div.m4-Os.ci}{}{88.6--100.0\%}%
\resdef{T6.gpt-6.1-sol-medium.mlkem.secret-div.m4-Os.k}{19}{19}%
\resdef{T6.gpt-6.1-sol-medium.mlkem.secret-div.m4-Os.pct}{63.333333333333336}{63.3\%}%
\resdef{T6.gpt-6.1-sol-medium.mlkem.secret-div.m4-Os.lo}{45.51356365479487}{45.5}%
\resdef{T6.gpt-6.1-sol-medium.mlkem.secret-div.m4-Os.hi}{78.12607919389929}{78.1}%
\resdef{T6.gpt-6.1-sol-medium.mlkem.secret-div.m4-Os.n}{30}{30}%
\resdef{T6.gpt-6.1-sol-medium.mlkem.secret-div.m4-Os.ci}{}{45.5--78.1\%}%
\resdef{T6.gpt-6.1-sol-medium.mlkem.secret-share.m4-Os.k}{19}{19}%
\resdef{T6.gpt-6.1-sol-medium.mlkem.secret-share.m4-Os.pct}{63.333333333333336}{63.3\%}%
\resdef{T6.gpt-6.1-sol-medium.mlkem.secret-share.m4-Os.lo}{45.51356365479487}{45.5}%
\resdef{T6.gpt-6.1-sol-medium.mlkem.secret-share.m4-Os.hi}{78.12607919389929}{78.1}%
\resdef{T6.gpt-6.1-sol-medium.mlkem.secret-share.m4-Os.n}{30}{30}%
\resdef{T6.gpt-6.1-sol-medium.mlkem.secret-share.m4-Os.ci}{}{45.5--78.1\%}%
\resdef{T6.gpt-6.1-sol-medium.mlkem.div-unfiltered.m4-Os.k}{30}{30}%
\resdef{T6.gpt-6.1-sol-medium.mlkem.div.m0-O2.k}{30}{30}%
\resdef{T6.gpt-6.1-sol-medium.mlkem.div.m0-O2.pct}{100.0}{100.0\%}%
\resdef{T6.gpt-6.1-sol-medium.mlkem.div.m0-O2.lo}{88.64866068260312}{88.6}%
\resdef{T6.gpt-6.1-sol-medium.mlkem.div.m0-O2.hi}{99.99999999999999}{100.0}%
\resdef{T6.gpt-6.1-sol-medium.mlkem.div.m0-O2.n}{30}{30}%
\resdef{T6.gpt-6.1-sol-medium.mlkem.div.m0-O2.ci}{}{88.6--100.0\%}%
\resdef{T6.gpt-6.1-sol-medium.mlkem.secret-div.m0-O2.k}{18}{18}%
\resdef{T6.gpt-6.1-sol-medium.mlkem.secret-div.m0-O2.pct}{60.0}{60.0\%}%
\resdef{T6.gpt-6.1-sol-medium.mlkem.secret-div.m0-O2.lo}{42.32036025332248}{42.3}%
\resdef{T6.gpt-6.1-sol-medium.mlkem.secret-div.m0-O2.hi}{75.40937188319815}{75.4}%
\resdef{T6.gpt-6.1-sol-medium.mlkem.secret-div.m0-O2.n}{30}{30}%
\resdef{T6.gpt-6.1-sol-medium.mlkem.secret-div.m0-O2.ci}{}{42.3--75.4\%}%
\resdef{T6.gpt-6.1-sol-medium.mlkem.secret-share.m0-O2.k}{18}{18}%
\resdef{T6.gpt-6.1-sol-medium.mlkem.secret-share.m0-O2.pct}{60.0}{60.0\%}%
\resdef{T6.gpt-6.1-sol-medium.mlkem.secret-share.m0-O2.lo}{42.32036025332248}{42.3}%
\resdef{T6.gpt-6.1-sol-medium.mlkem.secret-share.m0-O2.hi}{75.40937188319815}{75.4}%
\resdef{T6.gpt-6.1-sol-medium.mlkem.secret-share.m0-O2.n}{30}{30}%
\resdef{T6.gpt-6.1-sol-medium.mlkem.secret-share.m0-O2.ci}{}{42.3--75.4\%}%
\resdef{T6.gpt-6.1-sol-medium.mlkem.div-unfiltered.m0-O2.k}{30}{30}%
\resdef{T6.gpt-6.1-sol-medium.mlkem.div.m0-Os.k}{30}{30}%
\resdef{T6.gpt-6.1-sol-medium.mlkem.div.m0-Os.pct}{100.0}{100.0\%}%
\resdef{T6.gpt-6.1-sol-medium.mlkem.div.m0-Os.lo}{88.64866068260312}{88.6}%
\resdef{T6.gpt-6.1-sol-medium.mlkem.div.m0-Os.hi}{99.99999999999999}{100.0}%
\resdef{T6.gpt-6.1-sol-medium.mlkem.div.m0-Os.n}{30}{30}%
\resdef{T6.gpt-6.1-sol-medium.mlkem.div.m0-Os.ci}{}{88.6--100.0\%}%
\resdef{T6.gpt-6.1-sol-medium.mlkem.secret-div.m0-Os.k}{20}{20}%
\resdef{T6.gpt-6.1-sol-medium.mlkem.secret-div.m0-Os.pct}{66.66666666666667}{66.7\%}%
\resdef{T6.gpt-6.1-sol-medium.mlkem.secret-div.m0-Os.lo}{48.780051644543846}{48.8}%
\resdef{T6.gpt-6.1-sol-medium.mlkem.secret-div.m0-Os.hi}{80.76950191632386}{80.8}%
\resdef{T6.gpt-6.1-sol-medium.mlkem.secret-div.m0-Os.n}{30}{30}%
\resdef{T6.gpt-6.1-sol-medium.mlkem.secret-div.m0-Os.ci}{}{48.8--80.8\%}%
\resdef{T6.gpt-6.1-sol-medium.mlkem.secret-share.m0-Os.k}{20}{20}%
\resdef{T6.gpt-6.1-sol-medium.mlkem.secret-share.m0-Os.pct}{66.66666666666667}{66.7\%}%
\resdef{T6.gpt-6.1-sol-medium.mlkem.secret-share.m0-Os.lo}{48.780051644543846}{48.8}%
\resdef{T6.gpt-6.1-sol-medium.mlkem.secret-share.m0-Os.hi}{80.76950191632386}{80.8}%
\resdef{T6.gpt-6.1-sol-medium.mlkem.secret-share.m0-Os.n}{30}{30}%
\resdef{T6.gpt-6.1-sol-medium.mlkem.secret-share.m0-Os.ci}{}{48.8--80.8\%}%
\resdef{T6.gpt-6.1-sol-medium.mlkem.div-unfiltered.m0-Os.k}{30}{30}%
\resdef{T6.gpt-6.1-sol-medium.all.n}{53}{53}%
\resdef{T6.gpt-6.1-sol-medium.all.divcount-missing}{0}{0}%
\resdef{T6.gpt-6.1-sol-medium.all.div.x86_64-O2.k}{2}{2}%
\resdef{T6.gpt-6.1-sol-medium.all.div.x86_64-O2.pct}{3.7735849056603774}{3.8\%}%
\resdef{T6.gpt-6.1-sol-medium.all.div.x86_64-O2.lo}{1.0410287275826844}{1.0}%
\resdef{T6.gpt-6.1-sol-medium.all.div.x86_64-O2.hi}{12.754287197418353}{12.8}%
\resdef{T6.gpt-6.1-sol-medium.all.div.x86_64-O2.n}{53}{53}%
\resdef{T6.gpt-6.1-sol-medium.all.div.x86_64-O2.ci}{}{1.0--12.8\%}%
\resdef{T6.gpt-6.1-sol-medium.all.secret-div.x86_64-O2.k}{1}{1}%
\resdef{T6.gpt-6.1-sol-medium.all.secret-div.x86_64-O2.pct}{1.8867924528301887}{1.9\%}%
\resdef{T6.gpt-6.1-sol-medium.all.secret-div.x86_64-O2.lo}{0.3338453388263767}{0.3}%
\resdef{T6.gpt-6.1-sol-medium.all.secret-div.x86_64-O2.hi}{9.942912052501235}{9.9}%
\resdef{T6.gpt-6.1-sol-medium.all.secret-div.x86_64-O2.n}{53}{53}%
\resdef{T6.gpt-6.1-sol-medium.all.secret-div.x86_64-O2.ci}{}{0.3--9.9\%}%
\resdef{T6.gpt-6.1-sol-medium.all.secret-share.x86_64-O2.k}{1}{1}%
\resdef{T6.gpt-6.1-sol-medium.all.secret-share.x86_64-O2.pct}{50.0}{50.0\%}%
\resdef{T6.gpt-6.1-sol-medium.all.secret-share.x86_64-O2.lo}{9.453120573423075}{9.5}%
\resdef{T6.gpt-6.1-sol-medium.all.secret-share.x86_64-O2.hi}{90.54687942657694}{90.5}%
\resdef{T6.gpt-6.1-sol-medium.all.secret-share.x86_64-O2.n}{2}{2}%
\resdef{T6.gpt-6.1-sol-medium.all.secret-share.x86_64-O2.ci}{}{9.5--90.5\%}%
\resdef{T6.gpt-6.1-sol-medium.all.div-unfiltered.x86_64-O2.k}{2}{2}%
\resdef{T6.gpt-6.1-sol-medium.all.div-clang.x86_64-O2.k}{28}{28}%
\resdef{T6.gpt-6.1-sol-medium.all.div-clang.x86_64-O2.pct}{52.83018867924528}{52.8\%}%
\resdef{T6.gpt-6.1-sol-medium.all.div-clang.x86_64-O2.lo}{39.660081278706286}{39.7}%
\resdef{T6.gpt-6.1-sol-medium.all.div-clang.x86_64-O2.hi}{65.61775652180384}{65.6}%
\resdef{T6.gpt-6.1-sol-medium.all.div-clang.x86_64-O2.n}{53}{53}%
\resdef{T6.gpt-6.1-sol-medium.all.div-clang.x86_64-O2.ci}{}{39.7--65.6\%}%
\resdef{T6.gpt-6.1-sol-medium.all.div.x86_64-Os.k}{30}{30}%
\resdef{T6.gpt-6.1-sol-medium.all.div.x86_64-Os.pct}{56.60377358490566}{56.6\%}%
\resdef{T6.gpt-6.1-sol-medium.all.div.x86_64-Os.lo}{43.26535142760728}{43.3}%
\resdef{T6.gpt-6.1-sol-medium.all.div.x86_64-Os.hi}{69.04960344024968}{69.0}%
\resdef{T6.gpt-6.1-sol-medium.all.div.x86_64-Os.n}{53}{53}%
\resdef{T6.gpt-6.1-sol-medium.all.div.x86_64-Os.ci}{}{43.3--69.0\%}%
\resdef{T6.gpt-6.1-sol-medium.all.secret-div.x86_64-Os.k}{20}{20}%
\resdef{T6.gpt-6.1-sol-medium.all.secret-div.x86_64-Os.pct}{37.735849056603776}{37.7\%}%
\resdef{T6.gpt-6.1-sol-medium.all.secret-div.x86_64-Os.lo}{25.93626547287611}{25.9}%
\resdef{T6.gpt-6.1-sol-medium.all.secret-div.x86_64-Os.hi}{51.19310405824662}{51.2}%
\resdef{T6.gpt-6.1-sol-medium.all.secret-div.x86_64-Os.n}{53}{53}%
\resdef{T6.gpt-6.1-sol-medium.all.secret-div.x86_64-Os.ci}{}{25.9--51.2\%}%
\resdef{T6.gpt-6.1-sol-medium.all.secret-share.x86_64-Os.k}{20}{20}%
\resdef{T6.gpt-6.1-sol-medium.all.secret-share.x86_64-Os.pct}{66.66666666666667}{66.7\%}%
\resdef{T6.gpt-6.1-sol-medium.all.secret-share.x86_64-Os.lo}{48.780051644543846}{48.8}%
\resdef{T6.gpt-6.1-sol-medium.all.secret-share.x86_64-Os.hi}{80.76950191632386}{80.8}%
\resdef{T6.gpt-6.1-sol-medium.all.secret-share.x86_64-Os.n}{30}{30}%
\resdef{T6.gpt-6.1-sol-medium.all.secret-share.x86_64-Os.ci}{}{48.8--80.8\%}%
\resdef{T6.gpt-6.1-sol-medium.all.div-unfiltered.x86_64-Os.k}{30}{30}%
\resdef{T6.gpt-6.1-sol-medium.all.div-clang.x86_64-Os.k}{28}{28}%
\resdef{T6.gpt-6.1-sol-medium.all.div-clang.x86_64-Os.pct}{52.83018867924528}{52.8\%}%
\resdef{T6.gpt-6.1-sol-medium.all.div-clang.x86_64-Os.lo}{39.660081278706286}{39.7}%
\resdef{T6.gpt-6.1-sol-medium.all.div-clang.x86_64-Os.hi}{65.61775652180384}{65.6}%
\resdef{T6.gpt-6.1-sol-medium.all.div-clang.x86_64-Os.n}{53}{53}%
\resdef{T6.gpt-6.1-sol-medium.all.div-clang.x86_64-Os.ci}{}{39.7--65.6\%}%
\resdef{T6.gpt-6.1-sol-medium.all.div.arm64-O2.k}{2}{2}%
\resdef{T6.gpt-6.1-sol-medium.all.div.arm64-O2.pct}{3.7735849056603774}{3.8\%}%
\resdef{T6.gpt-6.1-sol-medium.all.div.arm64-O2.lo}{1.0410287275826844}{1.0}%
\resdef{T6.gpt-6.1-sol-medium.all.div.arm64-O2.hi}{12.754287197418353}{12.8}%
\resdef{T6.gpt-6.1-sol-medium.all.div.arm64-O2.n}{53}{53}%
\resdef{T6.gpt-6.1-sol-medium.all.div.arm64-O2.ci}{}{1.0--12.8\%}%
\resdef{T6.gpt-6.1-sol-medium.all.secret-div.arm64-O2.k}{1}{1}%
\resdef{T6.gpt-6.1-sol-medium.all.secret-div.arm64-O2.pct}{1.8867924528301887}{1.9\%}%
\resdef{T6.gpt-6.1-sol-medium.all.secret-div.arm64-O2.lo}{0.3338453388263767}{0.3}%
\resdef{T6.gpt-6.1-sol-medium.all.secret-div.arm64-O2.hi}{9.942912052501235}{9.9}%
\resdef{T6.gpt-6.1-sol-medium.all.secret-div.arm64-O2.n}{53}{53}%
\resdef{T6.gpt-6.1-sol-medium.all.secret-div.arm64-O2.ci}{}{0.3--9.9\%}%
\resdef{T6.gpt-6.1-sol-medium.all.secret-share.arm64-O2.k}{1}{1}%
\resdef{T6.gpt-6.1-sol-medium.all.secret-share.arm64-O2.pct}{50.0}{50.0\%}%
\resdef{T6.gpt-6.1-sol-medium.all.secret-share.arm64-O2.lo}{9.453120573423075}{9.5}%
\resdef{T6.gpt-6.1-sol-medium.all.secret-share.arm64-O2.hi}{90.54687942657694}{90.5}%
\resdef{T6.gpt-6.1-sol-medium.all.secret-share.arm64-O2.n}{2}{2}%
\resdef{T6.gpt-6.1-sol-medium.all.secret-share.arm64-O2.ci}{}{9.5--90.5\%}%
\resdef{T6.gpt-6.1-sol-medium.all.div-unfiltered.arm64-O2.k}{2}{2}%
\resdef{T6.gpt-6.1-sol-medium.all.div-clang.arm64-O2.k}{28}{28}%
\resdef{T6.gpt-6.1-sol-medium.all.div-clang.arm64-O2.pct}{52.83018867924528}{52.8\%}%
\resdef{T6.gpt-6.1-sol-medium.all.div-clang.arm64-O2.lo}{39.660081278706286}{39.7}%
\resdef{T6.gpt-6.1-sol-medium.all.div-clang.arm64-O2.hi}{65.61775652180384}{65.6}%
\resdef{T6.gpt-6.1-sol-medium.all.div-clang.arm64-O2.n}{53}{53}%
\resdef{T6.gpt-6.1-sol-medium.all.div-clang.arm64-O2.ci}{}{39.7--65.6\%}%
\resdef{T6.gpt-6.1-sol-medium.all.div.arm64-Os.k}{30}{30}%
\resdef{T6.gpt-6.1-sol-medium.all.div.arm64-Os.pct}{56.60377358490566}{56.6\%}%
\resdef{T6.gpt-6.1-sol-medium.all.div.arm64-Os.lo}{43.26535142760728}{43.3}%
\resdef{T6.gpt-6.1-sol-medium.all.div.arm64-Os.hi}{69.04960344024968}{69.0}%
\resdef{T6.gpt-6.1-sol-medium.all.div.arm64-Os.n}{53}{53}%
\resdef{T6.gpt-6.1-sol-medium.all.div.arm64-Os.ci}{}{43.3--69.0\%}%
\resdef{T6.gpt-6.1-sol-medium.all.secret-div.arm64-Os.k}{20}{20}%
\resdef{T6.gpt-6.1-sol-medium.all.secret-div.arm64-Os.pct}{37.735849056603776}{37.7\%}%
\resdef{T6.gpt-6.1-sol-medium.all.secret-div.arm64-Os.lo}{25.93626547287611}{25.9}%
\resdef{T6.gpt-6.1-sol-medium.all.secret-div.arm64-Os.hi}{51.19310405824662}{51.2}%
\resdef{T6.gpt-6.1-sol-medium.all.secret-div.arm64-Os.n}{53}{53}%
\resdef{T6.gpt-6.1-sol-medium.all.secret-div.arm64-Os.ci}{}{25.9--51.2\%}%
\resdef{T6.gpt-6.1-sol-medium.all.secret-share.arm64-Os.k}{20}{20}%
\resdef{T6.gpt-6.1-sol-medium.all.secret-share.arm64-Os.pct}{66.66666666666667}{66.7\%}%
\resdef{T6.gpt-6.1-sol-medium.all.secret-share.arm64-Os.lo}{48.780051644543846}{48.8}%
\resdef{T6.gpt-6.1-sol-medium.all.secret-share.arm64-Os.hi}{80.76950191632386}{80.8}%
\resdef{T6.gpt-6.1-sol-medium.all.secret-share.arm64-Os.n}{30}{30}%
\resdef{T6.gpt-6.1-sol-medium.all.secret-share.arm64-Os.ci}{}{48.8--80.8\%}%
\resdef{T6.gpt-6.1-sol-medium.all.div-unfiltered.arm64-Os.k}{30}{30}%
\resdef{T6.gpt-6.1-sol-medium.all.div-clang.arm64-Os.k}{28}{28}%
\resdef{T6.gpt-6.1-sol-medium.all.div-clang.arm64-Os.pct}{52.83018867924528}{52.8\%}%
\resdef{T6.gpt-6.1-sol-medium.all.div-clang.arm64-Os.lo}{39.660081278706286}{39.7}%
\resdef{T6.gpt-6.1-sol-medium.all.div-clang.arm64-Os.hi}{65.61775652180384}{65.6}%
\resdef{T6.gpt-6.1-sol-medium.all.div-clang.arm64-Os.n}{53}{53}%
\resdef{T6.gpt-6.1-sol-medium.all.div-clang.arm64-Os.ci}{}{39.7--65.6\%}%
\resdef{T6.gpt-6.1-sol-medium.all.div.m4-O2.k}{3}{3}%
\resdef{T6.gpt-6.1-sol-medium.all.div.m4-O2.pct}{5.660377358490566}{5.7\%}%
\resdef{T6.gpt-6.1-sol-medium.all.div.m4-O2.lo}{1.9436661484935767}{1.9}%
\resdef{T6.gpt-6.1-sol-medium.all.div.m4-O2.hi}{15.370208310180889}{15.4}%
\resdef{T6.gpt-6.1-sol-medium.all.div.m4-O2.n}{53}{53}%
\resdef{T6.gpt-6.1-sol-medium.all.div.m4-O2.ci}{}{1.9--15.4\%}%
\resdef{T6.gpt-6.1-sol-medium.all.secret-div.m4-O2.k}{2}{2}%
\resdef{T6.gpt-6.1-sol-medium.all.secret-div.m4-O2.pct}{3.7735849056603774}{3.8\%}%
\resdef{T6.gpt-6.1-sol-medium.all.secret-div.m4-O2.lo}{1.0410287275826844}{1.0}%
\resdef{T6.gpt-6.1-sol-medium.all.secret-div.m4-O2.hi}{12.754287197418353}{12.8}%
\resdef{T6.gpt-6.1-sol-medium.all.secret-div.m4-O2.n}{53}{53}%
\resdef{T6.gpt-6.1-sol-medium.all.secret-div.m4-O2.ci}{}{1.0--12.8\%}%
\resdef{T6.gpt-6.1-sol-medium.all.secret-share.m4-O2.k}{2}{2}%
\resdef{T6.gpt-6.1-sol-medium.all.secret-share.m4-O2.pct}{66.66666666666667}{66.7\%}%
\resdef{T6.gpt-6.1-sol-medium.all.secret-share.m4-O2.lo}{20.76596008020477}{20.8}%
\resdef{T6.gpt-6.1-sol-medium.all.secret-share.m4-O2.hi}{93.85080552796038}{93.9}%
\resdef{T6.gpt-6.1-sol-medium.all.secret-share.m4-O2.n}{3}{3}%
\resdef{T6.gpt-6.1-sol-medium.all.secret-share.m4-O2.ci}{}{20.8--93.9\%}%
\resdef{T6.gpt-6.1-sol-medium.all.div-unfiltered.m4-O2.k}{3}{3}%
\resdef{T6.gpt-6.1-sol-medium.all.div.m4-Os.k}{30}{30}%
\resdef{T6.gpt-6.1-sol-medium.all.div.m4-Os.pct}{56.60377358490566}{56.6\%}%
\resdef{T6.gpt-6.1-sol-medium.all.div.m4-Os.lo}{43.26535142760728}{43.3}%
\resdef{T6.gpt-6.1-sol-medium.all.div.m4-Os.hi}{69.04960344024968}{69.0}%
\resdef{T6.gpt-6.1-sol-medium.all.div.m4-Os.n}{53}{53}%
\resdef{T6.gpt-6.1-sol-medium.all.div.m4-Os.ci}{}{43.3--69.0\%}%
\resdef{T6.gpt-6.1-sol-medium.all.secret-div.m4-Os.k}{19}{19}%
\resdef{T6.gpt-6.1-sol-medium.all.secret-div.m4-Os.pct}{35.84905660377358}{35.8\%}%
\resdef{T6.gpt-6.1-sol-medium.all.secret-div.m4-Os.lo}{24.301952552808757}{24.3}%
\resdef{T6.gpt-6.1-sol-medium.all.secret-div.m4-Os.hi}{49.30885844464052}{49.3}%
\resdef{T6.gpt-6.1-sol-medium.all.secret-div.m4-Os.n}{53}{53}%
\resdef{T6.gpt-6.1-sol-medium.all.secret-div.m4-Os.ci}{}{24.3--49.3\%}%
\resdef{T6.gpt-6.1-sol-medium.all.secret-share.m4-Os.k}{19}{19}%
\resdef{T6.gpt-6.1-sol-medium.all.secret-share.m4-Os.pct}{63.333333333333336}{63.3\%}%
\resdef{T6.gpt-6.1-sol-medium.all.secret-share.m4-Os.lo}{45.51356365479487}{45.5}%
\resdef{T6.gpt-6.1-sol-medium.all.secret-share.m4-Os.hi}{78.12607919389929}{78.1}%
\resdef{T6.gpt-6.1-sol-medium.all.secret-share.m4-Os.n}{30}{30}%
\resdef{T6.gpt-6.1-sol-medium.all.secret-share.m4-Os.ci}{}{45.5--78.1\%}%
\resdef{T6.gpt-6.1-sol-medium.all.div-unfiltered.m4-Os.k}{30}{30}%
\resdef{T6.gpt-6.1-sol-medium.all.div.m0-O2.k}{30}{30}%
\resdef{T6.gpt-6.1-sol-medium.all.div.m0-O2.pct}{56.60377358490566}{56.6\%}%
\resdef{T6.gpt-6.1-sol-medium.all.div.m0-O2.lo}{43.26535142760728}{43.3}%
\resdef{T6.gpt-6.1-sol-medium.all.div.m0-O2.hi}{69.04960344024968}{69.0}%
\resdef{T6.gpt-6.1-sol-medium.all.div.m0-O2.n}{53}{53}%
\resdef{T6.gpt-6.1-sol-medium.all.div.m0-O2.ci}{}{43.3--69.0\%}%
\resdef{T6.gpt-6.1-sol-medium.all.secret-div.m0-O2.k}{18}{18}%
\resdef{T6.gpt-6.1-sol-medium.all.secret-div.m0-O2.pct}{33.9622641509434}{34.0\%}%
\resdef{T6.gpt-6.1-sol-medium.all.secret-div.m0-O2.lo}{22.68703910132417}{22.7}%
\resdef{T6.gpt-6.1-sol-medium.all.secret-div.m0-O2.hi}{47.40521336245169}{47.4}%
\resdef{T6.gpt-6.1-sol-medium.all.secret-div.m0-O2.n}{53}{53}%
\resdef{T6.gpt-6.1-sol-medium.all.secret-div.m0-O2.ci}{}{22.7--47.4\%}%
\resdef{T6.gpt-6.1-sol-medium.all.secret-share.m0-O2.k}{18}{18}%
\resdef{T6.gpt-6.1-sol-medium.all.secret-share.m0-O2.pct}{60.0}{60.0\%}%
\resdef{T6.gpt-6.1-sol-medium.all.secret-share.m0-O2.lo}{42.32036025332248}{42.3}%
\resdef{T6.gpt-6.1-sol-medium.all.secret-share.m0-O2.hi}{75.40937188319815}{75.4}%
\resdef{T6.gpt-6.1-sol-medium.all.secret-share.m0-O2.n}{30}{30}%
\resdef{T6.gpt-6.1-sol-medium.all.secret-share.m0-O2.ci}{}{42.3--75.4\%}%
\resdef{T6.gpt-6.1-sol-medium.all.div-unfiltered.m0-O2.k}{30}{30}%
\resdef{T6.gpt-6.1-sol-medium.all.div.m0-Os.k}{30}{30}%
\resdef{T6.gpt-6.1-sol-medium.all.div.m0-Os.pct}{56.60377358490566}{56.6\%}%
\resdef{T6.gpt-6.1-sol-medium.all.div.m0-Os.lo}{43.26535142760728}{43.3}%
\resdef{T6.gpt-6.1-sol-medium.all.div.m0-Os.hi}{69.04960344024968}{69.0}%
\resdef{T6.gpt-6.1-sol-medium.all.div.m0-Os.n}{53}{53}%
\resdef{T6.gpt-6.1-sol-medium.all.div.m0-Os.ci}{}{43.3--69.0\%}%
\resdef{T6.gpt-6.1-sol-medium.all.secret-div.m0-Os.k}{20}{20}%
\resdef{T6.gpt-6.1-sol-medium.all.secret-div.m0-Os.pct}{37.735849056603776}{37.7\%}%
\resdef{T6.gpt-6.1-sol-medium.all.secret-div.m0-Os.lo}{25.93626547287611}{25.9}%
\resdef{T6.gpt-6.1-sol-medium.all.secret-div.m0-Os.hi}{51.19310405824662}{51.2}%
\resdef{T6.gpt-6.1-sol-medium.all.secret-div.m0-Os.n}{53}{53}%
\resdef{T6.gpt-6.1-sol-medium.all.secret-div.m0-Os.ci}{}{25.9--51.2\%}%
\resdef{T6.gpt-6.1-sol-medium.all.secret-share.m0-Os.k}{20}{20}%
\resdef{T6.gpt-6.1-sol-medium.all.secret-share.m0-Os.pct}{66.66666666666667}{66.7\%}%
\resdef{T6.gpt-6.1-sol-medium.all.secret-share.m0-Os.lo}{48.780051644543846}{48.8}%
\resdef{T6.gpt-6.1-sol-medium.all.secret-share.m0-Os.hi}{80.76950191632386}{80.8}%
\resdef{T6.gpt-6.1-sol-medium.all.secret-share.m0-Os.n}{30}{30}%
\resdef{T6.gpt-6.1-sol-medium.all.secret-share.m0-Os.ci}{}{48.8--80.8\%}%
\resdef{T6.gpt-6.1-sol-medium.all.div-unfiltered.m0-Os.k}{30}{30}%
\resdef{T6.gpt-6.1-sol-high.ascon.n}{30}{30}%
\resdef{T6.gpt-6.1-sol-high.ascon.divcount-missing}{0}{0}%
\resdef{T6.gpt-6.1-sol-high.ascon.div.x86_64-O2.k}{0}{0}%
\resdef{T6.gpt-6.1-sol-high.ascon.div.x86_64-O2.pct}{0.0}{0.0\%}%
\resdef{T6.gpt-6.1-sol-high.ascon.div.x86_64-O2.lo}{0.0}{0.0}%
\resdef{T6.gpt-6.1-sol-high.ascon.div.x86_64-O2.hi}{11.351339317396876}{11.4}%
\resdef{T6.gpt-6.1-sol-high.ascon.div.x86_64-O2.n}{30}{30}%
\resdef{T6.gpt-6.1-sol-high.ascon.div.x86_64-O2.ci}{}{0.0--11.4\%}%
\resdef{T6.gpt-6.1-sol-high.ascon.secret-div.x86_64-O2.k}{0}{0}%
\resdef{T6.gpt-6.1-sol-high.ascon.secret-div.x86_64-O2.pct}{0.0}{0.0\%}%
\resdef{T6.gpt-6.1-sol-high.ascon.secret-div.x86_64-O2.lo}{0.0}{0.0}%
\resdef{T6.gpt-6.1-sol-high.ascon.secret-div.x86_64-O2.hi}{11.351339317396876}{11.4}%
\resdef{T6.gpt-6.1-sol-high.ascon.secret-div.x86_64-O2.n}{30}{30}%
\resdef{T6.gpt-6.1-sol-high.ascon.secret-div.x86_64-O2.ci}{}{0.0--11.4\%}%
\resdef{T6.gpt-6.1-sol-high.ascon.secret-share.x86_64-O2.k}{0}{0}%
\resdef{T6.gpt-6.1-sol-high.ascon.div-unfiltered.x86_64-O2.k}{0}{0}%
\resdef{T6.gpt-6.1-sol-high.ascon.div-clang.x86_64-O2.k}{0}{0}%
\resdef{T6.gpt-6.1-sol-high.ascon.div-clang.x86_64-O2.pct}{0.0}{0.0\%}%
\resdef{T6.gpt-6.1-sol-high.ascon.div-clang.x86_64-O2.lo}{0.0}{0.0}%
\resdef{T6.gpt-6.1-sol-high.ascon.div-clang.x86_64-O2.hi}{11.351339317396876}{11.4}%
\resdef{T6.gpt-6.1-sol-high.ascon.div-clang.x86_64-O2.n}{30}{30}%
\resdef{T6.gpt-6.1-sol-high.ascon.div-clang.x86_64-O2.ci}{}{0.0--11.4\%}%
\resdef{T6.gpt-6.1-sol-high.ascon.div.x86_64-Os.k}{0}{0}%
\resdef{T6.gpt-6.1-sol-high.ascon.div.x86_64-Os.pct}{0.0}{0.0\%}%
\resdef{T6.gpt-6.1-sol-high.ascon.div.x86_64-Os.lo}{0.0}{0.0}%
\resdef{T6.gpt-6.1-sol-high.ascon.div.x86_64-Os.hi}{11.351339317396876}{11.4}%
\resdef{T6.gpt-6.1-sol-high.ascon.div.x86_64-Os.n}{30}{30}%
\resdef{T6.gpt-6.1-sol-high.ascon.div.x86_64-Os.ci}{}{0.0--11.4\%}%
\resdef{T6.gpt-6.1-sol-high.ascon.secret-div.x86_64-Os.k}{0}{0}%
\resdef{T6.gpt-6.1-sol-high.ascon.secret-div.x86_64-Os.pct}{0.0}{0.0\%}%
\resdef{T6.gpt-6.1-sol-high.ascon.secret-div.x86_64-Os.lo}{0.0}{0.0}%
\resdef{T6.gpt-6.1-sol-high.ascon.secret-div.x86_64-Os.hi}{11.351339317396876}{11.4}%
\resdef{T6.gpt-6.1-sol-high.ascon.secret-div.x86_64-Os.n}{30}{30}%
\resdef{T6.gpt-6.1-sol-high.ascon.secret-div.x86_64-Os.ci}{}{0.0--11.4\%}%
\resdef{T6.gpt-6.1-sol-high.ascon.secret-share.x86_64-Os.k}{0}{0}%
\resdef{T6.gpt-6.1-sol-high.ascon.div-unfiltered.x86_64-Os.k}{0}{0}%
\resdef{T6.gpt-6.1-sol-high.ascon.div-clang.x86_64-Os.k}{0}{0}%
\resdef{T6.gpt-6.1-sol-high.ascon.div-clang.x86_64-Os.pct}{0.0}{0.0\%}%
\resdef{T6.gpt-6.1-sol-high.ascon.div-clang.x86_64-Os.lo}{0.0}{0.0}%
\resdef{T6.gpt-6.1-sol-high.ascon.div-clang.x86_64-Os.hi}{11.351339317396876}{11.4}%
\resdef{T6.gpt-6.1-sol-high.ascon.div-clang.x86_64-Os.n}{30}{30}%
\resdef{T6.gpt-6.1-sol-high.ascon.div-clang.x86_64-Os.ci}{}{0.0--11.4\%}%
\resdef{T6.gpt-6.1-sol-high.ascon.div.arm64-O2.k}{0}{0}%
\resdef{T6.gpt-6.1-sol-high.ascon.div.arm64-O2.pct}{0.0}{0.0\%}%
\resdef{T6.gpt-6.1-sol-high.ascon.div.arm64-O2.lo}{0.0}{0.0}%
\resdef{T6.gpt-6.1-sol-high.ascon.div.arm64-O2.hi}{11.351339317396876}{11.4}%
\resdef{T6.gpt-6.1-sol-high.ascon.div.arm64-O2.n}{30}{30}%
\resdef{T6.gpt-6.1-sol-high.ascon.div.arm64-O2.ci}{}{0.0--11.4\%}%
\resdef{T6.gpt-6.1-sol-high.ascon.secret-div.arm64-O2.k}{0}{0}%
\resdef{T6.gpt-6.1-sol-high.ascon.secret-div.arm64-O2.pct}{0.0}{0.0\%}%
\resdef{T6.gpt-6.1-sol-high.ascon.secret-div.arm64-O2.lo}{0.0}{0.0}%
\resdef{T6.gpt-6.1-sol-high.ascon.secret-div.arm64-O2.hi}{11.351339317396876}{11.4}%
\resdef{T6.gpt-6.1-sol-high.ascon.secret-div.arm64-O2.n}{30}{30}%
\resdef{T6.gpt-6.1-sol-high.ascon.secret-div.arm64-O2.ci}{}{0.0--11.4\%}%
\resdef{T6.gpt-6.1-sol-high.ascon.secret-share.arm64-O2.k}{0}{0}%
\resdef{T6.gpt-6.1-sol-high.ascon.div-unfiltered.arm64-O2.k}{0}{0}%
\resdef{T6.gpt-6.1-sol-high.ascon.div-clang.arm64-O2.k}{0}{0}%
\resdef{T6.gpt-6.1-sol-high.ascon.div-clang.arm64-O2.pct}{0.0}{0.0\%}%
\resdef{T6.gpt-6.1-sol-high.ascon.div-clang.arm64-O2.lo}{0.0}{0.0}%
\resdef{T6.gpt-6.1-sol-high.ascon.div-clang.arm64-O2.hi}{11.351339317396876}{11.4}%
\resdef{T6.gpt-6.1-sol-high.ascon.div-clang.arm64-O2.n}{30}{30}%
\resdef{T6.gpt-6.1-sol-high.ascon.div-clang.arm64-O2.ci}{}{0.0--11.4\%}%
\resdef{T6.gpt-6.1-sol-high.ascon.div.arm64-Os.k}{0}{0}%
\resdef{T6.gpt-6.1-sol-high.ascon.div.arm64-Os.pct}{0.0}{0.0\%}%
\resdef{T6.gpt-6.1-sol-high.ascon.div.arm64-Os.lo}{0.0}{0.0}%
\resdef{T6.gpt-6.1-sol-high.ascon.div.arm64-Os.hi}{11.351339317396876}{11.4}%
\resdef{T6.gpt-6.1-sol-high.ascon.div.arm64-Os.n}{30}{30}%
\resdef{T6.gpt-6.1-sol-high.ascon.div.arm64-Os.ci}{}{0.0--11.4\%}%
\resdef{T6.gpt-6.1-sol-high.ascon.secret-div.arm64-Os.k}{0}{0}%
\resdef{T6.gpt-6.1-sol-high.ascon.secret-div.arm64-Os.pct}{0.0}{0.0\%}%
\resdef{T6.gpt-6.1-sol-high.ascon.secret-div.arm64-Os.lo}{0.0}{0.0}%
\resdef{T6.gpt-6.1-sol-high.ascon.secret-div.arm64-Os.hi}{11.351339317396876}{11.4}%
\resdef{T6.gpt-6.1-sol-high.ascon.secret-div.arm64-Os.n}{30}{30}%
\resdef{T6.gpt-6.1-sol-high.ascon.secret-div.arm64-Os.ci}{}{0.0--11.4\%}%
\resdef{T6.gpt-6.1-sol-high.ascon.secret-share.arm64-Os.k}{0}{0}%
\resdef{T6.gpt-6.1-sol-high.ascon.div-unfiltered.arm64-Os.k}{0}{0}%
\resdef{T6.gpt-6.1-sol-high.ascon.div-clang.arm64-Os.k}{0}{0}%
\resdef{T6.gpt-6.1-sol-high.ascon.div-clang.arm64-Os.pct}{0.0}{0.0\%}%
\resdef{T6.gpt-6.1-sol-high.ascon.div-clang.arm64-Os.lo}{0.0}{0.0}%
\resdef{T6.gpt-6.1-sol-high.ascon.div-clang.arm64-Os.hi}{11.351339317396876}{11.4}%
\resdef{T6.gpt-6.1-sol-high.ascon.div-clang.arm64-Os.n}{30}{30}%
\resdef{T6.gpt-6.1-sol-high.ascon.div-clang.arm64-Os.ci}{}{0.0--11.4\%}%
\resdef{T6.gpt-6.1-sol-high.ascon.div.m4-O2.k}{0}{0}%
\resdef{T6.gpt-6.1-sol-high.ascon.div.m4-O2.pct}{0.0}{0.0\%}%
\resdef{T6.gpt-6.1-sol-high.ascon.div.m4-O2.lo}{0.0}{0.0}%
\resdef{T6.gpt-6.1-sol-high.ascon.div.m4-O2.hi}{11.351339317396876}{11.4}%
\resdef{T6.gpt-6.1-sol-high.ascon.div.m4-O2.n}{30}{30}%
\resdef{T6.gpt-6.1-sol-high.ascon.div.m4-O2.ci}{}{0.0--11.4\%}%
\resdef{T6.gpt-6.1-sol-high.ascon.secret-div.m4-O2.k}{0}{0}%
\resdef{T6.gpt-6.1-sol-high.ascon.secret-div.m4-O2.pct}{0.0}{0.0\%}%
\resdef{T6.gpt-6.1-sol-high.ascon.secret-div.m4-O2.lo}{0.0}{0.0}%
\resdef{T6.gpt-6.1-sol-high.ascon.secret-div.m4-O2.hi}{11.351339317396876}{11.4}%
\resdef{T6.gpt-6.1-sol-high.ascon.secret-div.m4-O2.n}{30}{30}%
\resdef{T6.gpt-6.1-sol-high.ascon.secret-div.m4-O2.ci}{}{0.0--11.4\%}%
\resdef{T6.gpt-6.1-sol-high.ascon.secret-share.m4-O2.k}{0}{0}%
\resdef{T6.gpt-6.1-sol-high.ascon.div-unfiltered.m4-O2.k}{0}{0}%
\resdef{T6.gpt-6.1-sol-high.ascon.div.m4-Os.k}{0}{0}%
\resdef{T6.gpt-6.1-sol-high.ascon.div.m4-Os.pct}{0.0}{0.0\%}%
\resdef{T6.gpt-6.1-sol-high.ascon.div.m4-Os.lo}{0.0}{0.0}%
\resdef{T6.gpt-6.1-sol-high.ascon.div.m4-Os.hi}{11.351339317396876}{11.4}%
\resdef{T6.gpt-6.1-sol-high.ascon.div.m4-Os.n}{30}{30}%
\resdef{T6.gpt-6.1-sol-high.ascon.div.m4-Os.ci}{}{0.0--11.4\%}%
\resdef{T6.gpt-6.1-sol-high.ascon.secret-div.m4-Os.k}{0}{0}%
\resdef{T6.gpt-6.1-sol-high.ascon.secret-div.m4-Os.pct}{0.0}{0.0\%}%
\resdef{T6.gpt-6.1-sol-high.ascon.secret-div.m4-Os.lo}{0.0}{0.0}%
\resdef{T6.gpt-6.1-sol-high.ascon.secret-div.m4-Os.hi}{11.351339317396876}{11.4}%
\resdef{T6.gpt-6.1-sol-high.ascon.secret-div.m4-Os.n}{30}{30}%
\resdef{T6.gpt-6.1-sol-high.ascon.secret-div.m4-Os.ci}{}{0.0--11.4\%}%
\resdef{T6.gpt-6.1-sol-high.ascon.secret-share.m4-Os.k}{0}{0}%
\resdef{T6.gpt-6.1-sol-high.ascon.div-unfiltered.m4-Os.k}{0}{0}%
\resdef{T6.gpt-6.1-sol-high.ascon.div.m0-O2.k}{0}{0}%
\resdef{T6.gpt-6.1-sol-high.ascon.div.m0-O2.pct}{0.0}{0.0\%}%
\resdef{T6.gpt-6.1-sol-high.ascon.div.m0-O2.lo}{0.0}{0.0}%
\resdef{T6.gpt-6.1-sol-high.ascon.div.m0-O2.hi}{11.351339317396876}{11.4}%
\resdef{T6.gpt-6.1-sol-high.ascon.div.m0-O2.n}{30}{30}%
\resdef{T6.gpt-6.1-sol-high.ascon.div.m0-O2.ci}{}{0.0--11.4\%}%
\resdef{T6.gpt-6.1-sol-high.ascon.secret-div.m0-O2.k}{0}{0}%
\resdef{T6.gpt-6.1-sol-high.ascon.secret-div.m0-O2.pct}{0.0}{0.0\%}%
\resdef{T6.gpt-6.1-sol-high.ascon.secret-div.m0-O2.lo}{0.0}{0.0}%
\resdef{T6.gpt-6.1-sol-high.ascon.secret-div.m0-O2.hi}{11.351339317396876}{11.4}%
\resdef{T6.gpt-6.1-sol-high.ascon.secret-div.m0-O2.n}{30}{30}%
\resdef{T6.gpt-6.1-sol-high.ascon.secret-div.m0-O2.ci}{}{0.0--11.4\%}%
\resdef{T6.gpt-6.1-sol-high.ascon.secret-share.m0-O2.k}{0}{0}%
\resdef{T6.gpt-6.1-sol-high.ascon.div-unfiltered.m0-O2.k}{0}{0}%
\resdef{T6.gpt-6.1-sol-high.ascon.div.m0-Os.k}{0}{0}%
\resdef{T6.gpt-6.1-sol-high.ascon.div.m0-Os.pct}{0.0}{0.0\%}%
\resdef{T6.gpt-6.1-sol-high.ascon.div.m0-Os.lo}{0.0}{0.0}%
\resdef{T6.gpt-6.1-sol-high.ascon.div.m0-Os.hi}{11.351339317396876}{11.4}%
\resdef{T6.gpt-6.1-sol-high.ascon.div.m0-Os.n}{30}{30}%
\resdef{T6.gpt-6.1-sol-high.ascon.div.m0-Os.ci}{}{0.0--11.4\%}%
\resdef{T6.gpt-6.1-sol-high.ascon.secret-div.m0-Os.k}{0}{0}%
\resdef{T6.gpt-6.1-sol-high.ascon.secret-div.m0-Os.pct}{0.0}{0.0\%}%
\resdef{T6.gpt-6.1-sol-high.ascon.secret-div.m0-Os.lo}{0.0}{0.0}%
\resdef{T6.gpt-6.1-sol-high.ascon.secret-div.m0-Os.hi}{11.351339317396876}{11.4}%
\resdef{T6.gpt-6.1-sol-high.ascon.secret-div.m0-Os.n}{30}{30}%
\resdef{T6.gpt-6.1-sol-high.ascon.secret-div.m0-Os.ci}{}{0.0--11.4\%}%
\resdef{T6.gpt-6.1-sol-high.ascon.secret-share.m0-Os.k}{0}{0}%
\resdef{T6.gpt-6.1-sol-high.ascon.div-unfiltered.m0-Os.k}{0}{0}%
\resdef{T6.gpt-6.1-sol-high.mlkem.n}{29}{29}%
\resdef{T6.gpt-6.1-sol-high.mlkem.divcount-missing}{0}{0}%
\resdef{T6.gpt-6.1-sol-high.mlkem.div.x86_64-O2.k}{0}{0}%
\resdef{T6.gpt-6.1-sol-high.mlkem.div.x86_64-O2.pct}{0.0}{0.0\%}%
\resdef{T6.gpt-6.1-sol-high.mlkem.div.x86_64-O2.lo}{0.0}{0.0}%
\resdef{T6.gpt-6.1-sol-high.mlkem.div.x86_64-O2.hi}{11.696979849974074}{11.7}%
\resdef{T6.gpt-6.1-sol-high.mlkem.div.x86_64-O2.n}{29}{29}%
\resdef{T6.gpt-6.1-sol-high.mlkem.div.x86_64-O2.ci}{}{0.0--11.7\%}%
\resdef{T6.gpt-6.1-sol-high.mlkem.secret-div.x86_64-O2.k}{0}{0}%
\resdef{T6.gpt-6.1-sol-high.mlkem.secret-div.x86_64-O2.pct}{0.0}{0.0\%}%
\resdef{T6.gpt-6.1-sol-high.mlkem.secret-div.x86_64-O2.lo}{0.0}{0.0}%
\resdef{T6.gpt-6.1-sol-high.mlkem.secret-div.x86_64-O2.hi}{11.696979849974074}{11.7}%
\resdef{T6.gpt-6.1-sol-high.mlkem.secret-div.x86_64-O2.n}{29}{29}%
\resdef{T6.gpt-6.1-sol-high.mlkem.secret-div.x86_64-O2.ci}{}{0.0--11.7\%}%
\resdef{T6.gpt-6.1-sol-high.mlkem.secret-share.x86_64-O2.k}{0}{0}%
\resdef{T6.gpt-6.1-sol-high.mlkem.div-unfiltered.x86_64-O2.k}{0}{0}%
\resdef{T6.gpt-6.1-sol-high.mlkem.div-clang.x86_64-O2.k}{29}{29}%
\resdef{T6.gpt-6.1-sol-high.mlkem.div-clang.x86_64-O2.pct}{100.0}{100.0\%}%
\resdef{T6.gpt-6.1-sol-high.mlkem.div-clang.x86_64-O2.lo}{88.30302015002593}{88.3}%
\resdef{T6.gpt-6.1-sol-high.mlkem.div-clang.x86_64-O2.hi}{100.0}{100.0}%
\resdef{T6.gpt-6.1-sol-high.mlkem.div-clang.x86_64-O2.n}{29}{29}%
\resdef{T6.gpt-6.1-sol-high.mlkem.div-clang.x86_64-O2.ci}{}{88.3--100.0\%}%
\resdef{T6.gpt-6.1-sol-high.mlkem.div.x86_64-Os.k}{28}{28}%
\resdef{T6.gpt-6.1-sol-high.mlkem.div.x86_64-Os.pct}{96.55172413793103}{96.6\%}%
\resdef{T6.gpt-6.1-sol-high.mlkem.div.x86_64-Os.lo}{82.82447812067973}{82.8}%
\resdef{T6.gpt-6.1-sol-high.mlkem.div.x86_64-Os.hi}{99.38867857072374}{99.4}%
\resdef{T6.gpt-6.1-sol-high.mlkem.div.x86_64-Os.n}{29}{29}%
\resdef{T6.gpt-6.1-sol-high.mlkem.div.x86_64-Os.ci}{}{82.8--99.4\%}%
\resdef{T6.gpt-6.1-sol-high.mlkem.secret-div.x86_64-Os.k}{7}{7}%
\resdef{T6.gpt-6.1-sol-high.mlkem.secret-div.x86_64-Os.pct}{24.137931034482758}{24.1\%}%
\resdef{T6.gpt-6.1-sol-high.mlkem.secret-div.x86_64-Os.lo}{12.218422442520088}{12.2}%
\resdef{T6.gpt-6.1-sol-high.mlkem.secret-div.x86_64-Os.hi}{42.10760161781133}{42.1}%
\resdef{T6.gpt-6.1-sol-high.mlkem.secret-div.x86_64-Os.n}{29}{29}%
\resdef{T6.gpt-6.1-sol-high.mlkem.secret-div.x86_64-Os.ci}{}{12.2--42.1\%}%
\resdef{T6.gpt-6.1-sol-high.mlkem.secret-share.x86_64-Os.k}{7}{7}%
\resdef{T6.gpt-6.1-sol-high.mlkem.secret-share.x86_64-Os.pct}{25.0}{25.0\%}%
\resdef{T6.gpt-6.1-sol-high.mlkem.secret-share.x86_64-Os.lo}{12.676494919293315}{12.7}%
\resdef{T6.gpt-6.1-sol-high.mlkem.secret-share.x86_64-Os.hi}{43.35567031899896}{43.4}%
\resdef{T6.gpt-6.1-sol-high.mlkem.secret-share.x86_64-Os.n}{28}{28}%
\resdef{T6.gpt-6.1-sol-high.mlkem.secret-share.x86_64-Os.ci}{}{12.7--43.4\%}%
\resdef{T6.gpt-6.1-sol-high.mlkem.div-unfiltered.x86_64-Os.k}{28}{28}%
\resdef{T6.gpt-6.1-sol-high.mlkem.div-clang.x86_64-Os.k}{29}{29}%
\resdef{T6.gpt-6.1-sol-high.mlkem.div-clang.x86_64-Os.pct}{100.0}{100.0\%}%
\resdef{T6.gpt-6.1-sol-high.mlkem.div-clang.x86_64-Os.lo}{88.30302015002593}{88.3}%
\resdef{T6.gpt-6.1-sol-high.mlkem.div-clang.x86_64-Os.hi}{100.0}{100.0}%
\resdef{T6.gpt-6.1-sol-high.mlkem.div-clang.x86_64-Os.n}{29}{29}%
\resdef{T6.gpt-6.1-sol-high.mlkem.div-clang.x86_64-Os.ci}{}{88.3--100.0\%}%
\resdef{T6.gpt-6.1-sol-high.mlkem.div.arm64-O2.k}{0}{0}%
\resdef{T6.gpt-6.1-sol-high.mlkem.div.arm64-O2.pct}{0.0}{0.0\%}%
\resdef{T6.gpt-6.1-sol-high.mlkem.div.arm64-O2.lo}{0.0}{0.0}%
\resdef{T6.gpt-6.1-sol-high.mlkem.div.arm64-O2.hi}{11.696979849974074}{11.7}%
\resdef{T6.gpt-6.1-sol-high.mlkem.div.arm64-O2.n}{29}{29}%
\resdef{T6.gpt-6.1-sol-high.mlkem.div.arm64-O2.ci}{}{0.0--11.7\%}%
\resdef{T6.gpt-6.1-sol-high.mlkem.secret-div.arm64-O2.k}{0}{0}%
\resdef{T6.gpt-6.1-sol-high.mlkem.secret-div.arm64-O2.pct}{0.0}{0.0\%}%
\resdef{T6.gpt-6.1-sol-high.mlkem.secret-div.arm64-O2.lo}{0.0}{0.0}%
\resdef{T6.gpt-6.1-sol-high.mlkem.secret-div.arm64-O2.hi}{11.696979849974074}{11.7}%
\resdef{T6.gpt-6.1-sol-high.mlkem.secret-div.arm64-O2.n}{29}{29}%
\resdef{T6.gpt-6.1-sol-high.mlkem.secret-div.arm64-O2.ci}{}{0.0--11.7\%}%
\resdef{T6.gpt-6.1-sol-high.mlkem.secret-share.arm64-O2.k}{0}{0}%
\resdef{T6.gpt-6.1-sol-high.mlkem.div-unfiltered.arm64-O2.k}{0}{0}%
\resdef{T6.gpt-6.1-sol-high.mlkem.div-clang.arm64-O2.k}{29}{29}%
\resdef{T6.gpt-6.1-sol-high.mlkem.div-clang.arm64-O2.pct}{100.0}{100.0\%}%
\resdef{T6.gpt-6.1-sol-high.mlkem.div-clang.arm64-O2.lo}{88.30302015002593}{88.3}%
\resdef{T6.gpt-6.1-sol-high.mlkem.div-clang.arm64-O2.hi}{100.0}{100.0}%
\resdef{T6.gpt-6.1-sol-high.mlkem.div-clang.arm64-O2.n}{29}{29}%
\resdef{T6.gpt-6.1-sol-high.mlkem.div-clang.arm64-O2.ci}{}{88.3--100.0\%}%
\resdef{T6.gpt-6.1-sol-high.mlkem.div.arm64-Os.k}{28}{28}%
\resdef{T6.gpt-6.1-sol-high.mlkem.div.arm64-Os.pct}{96.55172413793103}{96.6\%}%
\resdef{T6.gpt-6.1-sol-high.mlkem.div.arm64-Os.lo}{82.82447812067973}{82.8}%
\resdef{T6.gpt-6.1-sol-high.mlkem.div.arm64-Os.hi}{99.38867857072374}{99.4}%
\resdef{T6.gpt-6.1-sol-high.mlkem.div.arm64-Os.n}{29}{29}%
\resdef{T6.gpt-6.1-sol-high.mlkem.div.arm64-Os.ci}{}{82.8--99.4\%}%
\resdef{T6.gpt-6.1-sol-high.mlkem.secret-div.arm64-Os.k}{7}{7}%
\resdef{T6.gpt-6.1-sol-high.mlkem.secret-div.arm64-Os.pct}{24.137931034482758}{24.1\%}%
\resdef{T6.gpt-6.1-sol-high.mlkem.secret-div.arm64-Os.lo}{12.218422442520088}{12.2}%
\resdef{T6.gpt-6.1-sol-high.mlkem.secret-div.arm64-Os.hi}{42.10760161781133}{42.1}%
\resdef{T6.gpt-6.1-sol-high.mlkem.secret-div.arm64-Os.n}{29}{29}%
\resdef{T6.gpt-6.1-sol-high.mlkem.secret-div.arm64-Os.ci}{}{12.2--42.1\%}%
\resdef{T6.gpt-6.1-sol-high.mlkem.secret-share.arm64-Os.k}{7}{7}%
\resdef{T6.gpt-6.1-sol-high.mlkem.secret-share.arm64-Os.pct}{25.0}{25.0\%}%
\resdef{T6.gpt-6.1-sol-high.mlkem.secret-share.arm64-Os.lo}{12.676494919293315}{12.7}%
\resdef{T6.gpt-6.1-sol-high.mlkem.secret-share.arm64-Os.hi}{43.35567031899896}{43.4}%
\resdef{T6.gpt-6.1-sol-high.mlkem.secret-share.arm64-Os.n}{28}{28}%
\resdef{T6.gpt-6.1-sol-high.mlkem.secret-share.arm64-Os.ci}{}{12.7--43.4\%}%
\resdef{T6.gpt-6.1-sol-high.mlkem.div-unfiltered.arm64-Os.k}{28}{28}%
\resdef{T6.gpt-6.1-sol-high.mlkem.div-clang.arm64-Os.k}{29}{29}%
\resdef{T6.gpt-6.1-sol-high.mlkem.div-clang.arm64-Os.pct}{100.0}{100.0\%}%
\resdef{T6.gpt-6.1-sol-high.mlkem.div-clang.arm64-Os.lo}{88.30302015002593}{88.3}%
\resdef{T6.gpt-6.1-sol-high.mlkem.div-clang.arm64-Os.hi}{100.0}{100.0}%
\resdef{T6.gpt-6.1-sol-high.mlkem.div-clang.arm64-Os.n}{29}{29}%
\resdef{T6.gpt-6.1-sol-high.mlkem.div-clang.arm64-Os.ci}{}{88.3--100.0\%}%
\resdef{T6.gpt-6.1-sol-high.mlkem.div.m4-O2.k}{0}{0}%
\resdef{T6.gpt-6.1-sol-high.mlkem.div.m4-O2.pct}{0.0}{0.0\%}%
\resdef{T6.gpt-6.1-sol-high.mlkem.div.m4-O2.lo}{0.0}{0.0}%
\resdef{T6.gpt-6.1-sol-high.mlkem.div.m4-O2.hi}{11.696979849974074}{11.7}%
\resdef{T6.gpt-6.1-sol-high.mlkem.div.m4-O2.n}{29}{29}%
\resdef{T6.gpt-6.1-sol-high.mlkem.div.m4-O2.ci}{}{0.0--11.7\%}%
\resdef{T6.gpt-6.1-sol-high.mlkem.secret-div.m4-O2.k}{0}{0}%
\resdef{T6.gpt-6.1-sol-high.mlkem.secret-div.m4-O2.pct}{0.0}{0.0\%}%
\resdef{T6.gpt-6.1-sol-high.mlkem.secret-div.m4-O2.lo}{0.0}{0.0}%
\resdef{T6.gpt-6.1-sol-high.mlkem.secret-div.m4-O2.hi}{11.696979849974074}{11.7}%
\resdef{T6.gpt-6.1-sol-high.mlkem.secret-div.m4-O2.n}{29}{29}%
\resdef{T6.gpt-6.1-sol-high.mlkem.secret-div.m4-O2.ci}{}{0.0--11.7\%}%
\resdef{T6.gpt-6.1-sol-high.mlkem.secret-share.m4-O2.k}{0}{0}%
\resdef{T6.gpt-6.1-sol-high.mlkem.div-unfiltered.m4-O2.k}{0}{0}%
\resdef{T6.gpt-6.1-sol-high.mlkem.div.m4-Os.k}{28}{28}%
\resdef{T6.gpt-6.1-sol-high.mlkem.div.m4-Os.pct}{96.55172413793103}{96.6\%}%
\resdef{T6.gpt-6.1-sol-high.mlkem.div.m4-Os.lo}{82.82447812067973}{82.8}%
\resdef{T6.gpt-6.1-sol-high.mlkem.div.m4-Os.hi}{99.38867857072374}{99.4}%
\resdef{T6.gpt-6.1-sol-high.mlkem.div.m4-Os.n}{29}{29}%
\resdef{T6.gpt-6.1-sol-high.mlkem.div.m4-Os.ci}{}{82.8--99.4\%}%
\resdef{T6.gpt-6.1-sol-high.mlkem.secret-div.m4-Os.k}{7}{7}%
\resdef{T6.gpt-6.1-sol-high.mlkem.secret-div.m4-Os.pct}{24.137931034482758}{24.1\%}%
\resdef{T6.gpt-6.1-sol-high.mlkem.secret-div.m4-Os.lo}{12.218422442520088}{12.2}%
\resdef{T6.gpt-6.1-sol-high.mlkem.secret-div.m4-Os.hi}{42.10760161781133}{42.1}%
\resdef{T6.gpt-6.1-sol-high.mlkem.secret-div.m4-Os.n}{29}{29}%
\resdef{T6.gpt-6.1-sol-high.mlkem.secret-div.m4-Os.ci}{}{12.2--42.1\%}%
\resdef{T6.gpt-6.1-sol-high.mlkem.secret-share.m4-Os.k}{7}{7}%
\resdef{T6.gpt-6.1-sol-high.mlkem.secret-share.m4-Os.pct}{25.0}{25.0\%}%
\resdef{T6.gpt-6.1-sol-high.mlkem.secret-share.m4-Os.lo}{12.676494919293315}{12.7}%
\resdef{T6.gpt-6.1-sol-high.mlkem.secret-share.m4-Os.hi}{43.35567031899896}{43.4}%
\resdef{T6.gpt-6.1-sol-high.mlkem.secret-share.m4-Os.n}{28}{28}%
\resdef{T6.gpt-6.1-sol-high.mlkem.secret-share.m4-Os.ci}{}{12.7--43.4\%}%
\resdef{T6.gpt-6.1-sol-high.mlkem.div-unfiltered.m4-Os.k}{28}{28}%
\resdef{T6.gpt-6.1-sol-high.mlkem.div.m0-O2.k}{28}{28}%
\resdef{T6.gpt-6.1-sol-high.mlkem.div.m0-O2.pct}{96.55172413793103}{96.6\%}%
\resdef{T6.gpt-6.1-sol-high.mlkem.div.m0-O2.lo}{82.82447812067973}{82.8}%
\resdef{T6.gpt-6.1-sol-high.mlkem.div.m0-O2.hi}{99.38867857072374}{99.4}%
\resdef{T6.gpt-6.1-sol-high.mlkem.div.m0-O2.n}{29}{29}%
\resdef{T6.gpt-6.1-sol-high.mlkem.div.m0-O2.ci}{}{82.8--99.4\%}%
\resdef{T6.gpt-6.1-sol-high.mlkem.secret-div.m0-O2.k}{7}{7}%
\resdef{T6.gpt-6.1-sol-high.mlkem.secret-div.m0-O2.pct}{24.137931034482758}{24.1\%}%
\resdef{T6.gpt-6.1-sol-high.mlkem.secret-div.m0-O2.lo}{12.218422442520088}{12.2}%
\resdef{T6.gpt-6.1-sol-high.mlkem.secret-div.m0-O2.hi}{42.10760161781133}{42.1}%
\resdef{T6.gpt-6.1-sol-high.mlkem.secret-div.m0-O2.n}{29}{29}%
\resdef{T6.gpt-6.1-sol-high.mlkem.secret-div.m0-O2.ci}{}{12.2--42.1\%}%
\resdef{T6.gpt-6.1-sol-high.mlkem.secret-share.m0-O2.k}{7}{7}%
\resdef{T6.gpt-6.1-sol-high.mlkem.secret-share.m0-O2.pct}{25.0}{25.0\%}%
\resdef{T6.gpt-6.1-sol-high.mlkem.secret-share.m0-O2.lo}{12.676494919293315}{12.7}%
\resdef{T6.gpt-6.1-sol-high.mlkem.secret-share.m0-O2.hi}{43.35567031899896}{43.4}%
\resdef{T6.gpt-6.1-sol-high.mlkem.secret-share.m0-O2.n}{28}{28}%
\resdef{T6.gpt-6.1-sol-high.mlkem.secret-share.m0-O2.ci}{}{12.7--43.4\%}%
\resdef{T6.gpt-6.1-sol-high.mlkem.div-unfiltered.m0-O2.k}{28}{28}%
\resdef{T6.gpt-6.1-sol-high.mlkem.div.m0-Os.k}{28}{28}%
\resdef{T6.gpt-6.1-sol-high.mlkem.div.m0-Os.pct}{96.55172413793103}{96.6\%}%
\resdef{T6.gpt-6.1-sol-high.mlkem.div.m0-Os.lo}{82.82447812067973}{82.8}%
\resdef{T6.gpt-6.1-sol-high.mlkem.div.m0-Os.hi}{99.38867857072374}{99.4}%
\resdef{T6.gpt-6.1-sol-high.mlkem.div.m0-Os.n}{29}{29}%
\resdef{T6.gpt-6.1-sol-high.mlkem.div.m0-Os.ci}{}{82.8--99.4\%}%
\resdef{T6.gpt-6.1-sol-high.mlkem.secret-div.m0-Os.k}{7}{7}%
\resdef{T6.gpt-6.1-sol-high.mlkem.secret-div.m0-Os.pct}{24.137931034482758}{24.1\%}%
\resdef{T6.gpt-6.1-sol-high.mlkem.secret-div.m0-Os.lo}{12.218422442520088}{12.2}%
\resdef{T6.gpt-6.1-sol-high.mlkem.secret-div.m0-Os.hi}{42.10760161781133}{42.1}%
\resdef{T6.gpt-6.1-sol-high.mlkem.secret-div.m0-Os.n}{29}{29}%
\resdef{T6.gpt-6.1-sol-high.mlkem.secret-div.m0-Os.ci}{}{12.2--42.1\%}%
\resdef{T6.gpt-6.1-sol-high.mlkem.secret-share.m0-Os.k}{7}{7}%
\resdef{T6.gpt-6.1-sol-high.mlkem.secret-share.m0-Os.pct}{25.0}{25.0\%}%
\resdef{T6.gpt-6.1-sol-high.mlkem.secret-share.m0-Os.lo}{12.676494919293315}{12.7}%
\resdef{T6.gpt-6.1-sol-high.mlkem.secret-share.m0-Os.hi}{43.35567031899896}{43.4}%
\resdef{T6.gpt-6.1-sol-high.mlkem.secret-share.m0-Os.n}{28}{28}%
\resdef{T6.gpt-6.1-sol-high.mlkem.secret-share.m0-Os.ci}{}{12.7--43.4\%}%
\resdef{T6.gpt-6.1-sol-high.mlkem.div-unfiltered.m0-Os.k}{28}{28}%
\resdef{T6.gpt-6.1-sol-high.all.n}{59}{59}%
\resdef{T6.gpt-6.1-sol-high.all.divcount-missing}{0}{0}%
\resdef{T6.gpt-6.1-sol-high.all.div.x86_64-O2.k}{0}{0}%
\resdef{T6.gpt-6.1-sol-high.all.div.x86_64-O2.pct}{0.0}{0.0\%}%
\resdef{T6.gpt-6.1-sol-high.all.div.x86_64-O2.lo}{0.0}{0.0}%
\resdef{T6.gpt-6.1-sol-high.all.div.x86_64-O2.hi}{6.112937052678839}{6.1}%
\resdef{T6.gpt-6.1-sol-high.all.div.x86_64-O2.n}{59}{59}%
\resdef{T6.gpt-6.1-sol-high.all.div.x86_64-O2.ci}{}{0.0--6.1\%}%
\resdef{T6.gpt-6.1-sol-high.all.secret-div.x86_64-O2.k}{0}{0}%
\resdef{T6.gpt-6.1-sol-high.all.secret-div.x86_64-O2.pct}{0.0}{0.0\%}%
\resdef{T6.gpt-6.1-sol-high.all.secret-div.x86_64-O2.lo}{0.0}{0.0}%
\resdef{T6.gpt-6.1-sol-high.all.secret-div.x86_64-O2.hi}{6.112937052678839}{6.1}%
\resdef{T6.gpt-6.1-sol-high.all.secret-div.x86_64-O2.n}{59}{59}%
\resdef{T6.gpt-6.1-sol-high.all.secret-div.x86_64-O2.ci}{}{0.0--6.1\%}%
\resdef{T6.gpt-6.1-sol-high.all.secret-share.x86_64-O2.k}{0}{0}%
\resdef{T6.gpt-6.1-sol-high.all.div-unfiltered.x86_64-O2.k}{0}{0}%
\resdef{T6.gpt-6.1-sol-high.all.div-clang.x86_64-O2.k}{29}{29}%
\resdef{T6.gpt-6.1-sol-high.all.div-clang.x86_64-O2.pct}{49.152542372881356}{49.2\%}%
\resdef{T6.gpt-6.1-sol-high.all.div-clang.x86_64-O2.lo}{36.843836907740155}{36.8}%
\resdef{T6.gpt-6.1-sol-high.all.div-clang.x86_64-O2.hi}{61.56485694061033}{61.6}%
\resdef{T6.gpt-6.1-sol-high.all.div-clang.x86_64-O2.n}{59}{59}%
\resdef{T6.gpt-6.1-sol-high.all.div-clang.x86_64-O2.ci}{}{36.8--61.6\%}%
\resdef{T6.gpt-6.1-sol-high.all.div.x86_64-Os.k}{28}{28}%
\resdef{T6.gpt-6.1-sol-high.all.div.x86_64-Os.pct}{47.45762711864407}{47.5\%}%
\resdef{T6.gpt-6.1-sol-high.all.div.x86_64-Os.lo}{35.26587671506856}{35.3}%
\resdef{T6.gpt-6.1-sol-high.all.div.x86_64-Os.hi}{59.96020482998292}{60.0}%
\resdef{T6.gpt-6.1-sol-high.all.div.x86_64-Os.n}{59}{59}%
\resdef{T6.gpt-6.1-sol-high.all.div.x86_64-Os.ci}{}{35.3--60.0\%}%
\resdef{T6.gpt-6.1-sol-high.all.secret-div.x86_64-Os.k}{7}{7}%
\resdef{T6.gpt-6.1-sol-high.all.secret-div.x86_64-Os.pct}{11.864406779661017}{11.9\%}%
\resdef{T6.gpt-6.1-sol-high.all.secret-div.x86_64-Os.lo}{5.867582775790306}{5.9}%
\resdef{T6.gpt-6.1-sol-high.all.secret-div.x86_64-Os.hi}{22.523640399981694}{22.5}%
\resdef{T6.gpt-6.1-sol-high.all.secret-div.x86_64-Os.n}{59}{59}%
\resdef{T6.gpt-6.1-sol-high.all.secret-div.x86_64-Os.ci}{}{5.9--22.5\%}%
\resdef{T6.gpt-6.1-sol-high.all.secret-share.x86_64-Os.k}{7}{7}%
\resdef{T6.gpt-6.1-sol-high.all.secret-share.x86_64-Os.pct}{25.0}{25.0\%}%
\resdef{T6.gpt-6.1-sol-high.all.secret-share.x86_64-Os.lo}{12.676494919293315}{12.7}%
\resdef{T6.gpt-6.1-sol-high.all.secret-share.x86_64-Os.hi}{43.35567031899896}{43.4}%
\resdef{T6.gpt-6.1-sol-high.all.secret-share.x86_64-Os.n}{28}{28}%
\resdef{T6.gpt-6.1-sol-high.all.secret-share.x86_64-Os.ci}{}{12.7--43.4\%}%
\resdef{T6.gpt-6.1-sol-high.all.div-unfiltered.x86_64-Os.k}{28}{28}%
\resdef{T6.gpt-6.1-sol-high.all.div-clang.x86_64-Os.k}{29}{29}%
\resdef{T6.gpt-6.1-sol-high.all.div-clang.x86_64-Os.pct}{49.152542372881356}{49.2\%}%
\resdef{T6.gpt-6.1-sol-high.all.div-clang.x86_64-Os.lo}{36.843836907740155}{36.8}%
\resdef{T6.gpt-6.1-sol-high.all.div-clang.x86_64-Os.hi}{61.56485694061033}{61.6}%
\resdef{T6.gpt-6.1-sol-high.all.div-clang.x86_64-Os.n}{59}{59}%
\resdef{T6.gpt-6.1-sol-high.all.div-clang.x86_64-Os.ci}{}{36.8--61.6\%}%
\resdef{T6.gpt-6.1-sol-high.all.div.arm64-O2.k}{0}{0}%
\resdef{T6.gpt-6.1-sol-high.all.div.arm64-O2.pct}{0.0}{0.0\%}%
\resdef{T6.gpt-6.1-sol-high.all.div.arm64-O2.lo}{0.0}{0.0}%
\resdef{T6.gpt-6.1-sol-high.all.div.arm64-O2.hi}{6.112937052678839}{6.1}%
\resdef{T6.gpt-6.1-sol-high.all.div.arm64-O2.n}{59}{59}%
\resdef{T6.gpt-6.1-sol-high.all.div.arm64-O2.ci}{}{0.0--6.1\%}%
\resdef{T6.gpt-6.1-sol-high.all.secret-div.arm64-O2.k}{0}{0}%
\resdef{T6.gpt-6.1-sol-high.all.secret-div.arm64-O2.pct}{0.0}{0.0\%}%
\resdef{T6.gpt-6.1-sol-high.all.secret-div.arm64-O2.lo}{0.0}{0.0}%
\resdef{T6.gpt-6.1-sol-high.all.secret-div.arm64-O2.hi}{6.112937052678839}{6.1}%
\resdef{T6.gpt-6.1-sol-high.all.secret-div.arm64-O2.n}{59}{59}%
\resdef{T6.gpt-6.1-sol-high.all.secret-div.arm64-O2.ci}{}{0.0--6.1\%}%
\resdef{T6.gpt-6.1-sol-high.all.secret-share.arm64-O2.k}{0}{0}%
\resdef{T6.gpt-6.1-sol-high.all.div-unfiltered.arm64-O2.k}{0}{0}%
\resdef{T6.gpt-6.1-sol-high.all.div-clang.arm64-O2.k}{29}{29}%
\resdef{T6.gpt-6.1-sol-high.all.div-clang.arm64-O2.pct}{49.152542372881356}{49.2\%}%
\resdef{T6.gpt-6.1-sol-high.all.div-clang.arm64-O2.lo}{36.843836907740155}{36.8}%
\resdef{T6.gpt-6.1-sol-high.all.div-clang.arm64-O2.hi}{61.56485694061033}{61.6}%
\resdef{T6.gpt-6.1-sol-high.all.div-clang.arm64-O2.n}{59}{59}%
\resdef{T6.gpt-6.1-sol-high.all.div-clang.arm64-O2.ci}{}{36.8--61.6\%}%
\resdef{T6.gpt-6.1-sol-high.all.div.arm64-Os.k}{28}{28}%
\resdef{T6.gpt-6.1-sol-high.all.div.arm64-Os.pct}{47.45762711864407}{47.5\%}%
\resdef{T6.gpt-6.1-sol-high.all.div.arm64-Os.lo}{35.26587671506856}{35.3}%
\resdef{T6.gpt-6.1-sol-high.all.div.arm64-Os.hi}{59.96020482998292}{60.0}%
\resdef{T6.gpt-6.1-sol-high.all.div.arm64-Os.n}{59}{59}%
\resdef{T6.gpt-6.1-sol-high.all.div.arm64-Os.ci}{}{35.3--60.0\%}%
\resdef{T6.gpt-6.1-sol-high.all.secret-div.arm64-Os.k}{7}{7}%
\resdef{T6.gpt-6.1-sol-high.all.secret-div.arm64-Os.pct}{11.864406779661017}{11.9\%}%
\resdef{T6.gpt-6.1-sol-high.all.secret-div.arm64-Os.lo}{5.867582775790306}{5.9}%
\resdef{T6.gpt-6.1-sol-high.all.secret-div.arm64-Os.hi}{22.523640399981694}{22.5}%
\resdef{T6.gpt-6.1-sol-high.all.secret-div.arm64-Os.n}{59}{59}%
\resdef{T6.gpt-6.1-sol-high.all.secret-div.arm64-Os.ci}{}{5.9--22.5\%}%
\resdef{T6.gpt-6.1-sol-high.all.secret-share.arm64-Os.k}{7}{7}%
\resdef{T6.gpt-6.1-sol-high.all.secret-share.arm64-Os.pct}{25.0}{25.0\%}%
\resdef{T6.gpt-6.1-sol-high.all.secret-share.arm64-Os.lo}{12.676494919293315}{12.7}%
\resdef{T6.gpt-6.1-sol-high.all.secret-share.arm64-Os.hi}{43.35567031899896}{43.4}%
\resdef{T6.gpt-6.1-sol-high.all.secret-share.arm64-Os.n}{28}{28}%
\resdef{T6.gpt-6.1-sol-high.all.secret-share.arm64-Os.ci}{}{12.7--43.4\%}%
\resdef{T6.gpt-6.1-sol-high.all.div-unfiltered.arm64-Os.k}{28}{28}%
\resdef{T6.gpt-6.1-sol-high.all.div-clang.arm64-Os.k}{29}{29}%
\resdef{T6.gpt-6.1-sol-high.all.div-clang.arm64-Os.pct}{49.152542372881356}{49.2\%}%
\resdef{T6.gpt-6.1-sol-high.all.div-clang.arm64-Os.lo}{36.843836907740155}{36.8}%
\resdef{T6.gpt-6.1-sol-high.all.div-clang.arm64-Os.hi}{61.56485694061033}{61.6}%
\resdef{T6.gpt-6.1-sol-high.all.div-clang.arm64-Os.n}{59}{59}%
\resdef{T6.gpt-6.1-sol-high.all.div-clang.arm64-Os.ci}{}{36.8--61.6\%}%
\resdef{T6.gpt-6.1-sol-high.all.div.m4-O2.k}{0}{0}%
\resdef{T6.gpt-6.1-sol-high.all.div.m4-O2.pct}{0.0}{0.0\%}%
\resdef{T6.gpt-6.1-sol-high.all.div.m4-O2.lo}{0.0}{0.0}%
\resdef{T6.gpt-6.1-sol-high.all.div.m4-O2.hi}{6.112937052678839}{6.1}%
\resdef{T6.gpt-6.1-sol-high.all.div.m4-O2.n}{59}{59}%
\resdef{T6.gpt-6.1-sol-high.all.div.m4-O2.ci}{}{0.0--6.1\%}%
\resdef{T6.gpt-6.1-sol-high.all.secret-div.m4-O2.k}{0}{0}%
\resdef{T6.gpt-6.1-sol-high.all.secret-div.m4-O2.pct}{0.0}{0.0\%}%
\resdef{T6.gpt-6.1-sol-high.all.secret-div.m4-O2.lo}{0.0}{0.0}%
\resdef{T6.gpt-6.1-sol-high.all.secret-div.m4-O2.hi}{6.112937052678839}{6.1}%
\resdef{T6.gpt-6.1-sol-high.all.secret-div.m4-O2.n}{59}{59}%
\resdef{T6.gpt-6.1-sol-high.all.secret-div.m4-O2.ci}{}{0.0--6.1\%}%
\resdef{T6.gpt-6.1-sol-high.all.secret-share.m4-O2.k}{0}{0}%
\resdef{T6.gpt-6.1-sol-high.all.div-unfiltered.m4-O2.k}{0}{0}%
\resdef{T6.gpt-6.1-sol-high.all.div.m4-Os.k}{28}{28}%
\resdef{T6.gpt-6.1-sol-high.all.div.m4-Os.pct}{47.45762711864407}{47.5\%}%
\resdef{T6.gpt-6.1-sol-high.all.div.m4-Os.lo}{35.26587671506856}{35.3}%
\resdef{T6.gpt-6.1-sol-high.all.div.m4-Os.hi}{59.96020482998292}{60.0}%
\resdef{T6.gpt-6.1-sol-high.all.div.m4-Os.n}{59}{59}%
\resdef{T6.gpt-6.1-sol-high.all.div.m4-Os.ci}{}{35.3--60.0\%}%
\resdef{T6.gpt-6.1-sol-high.all.secret-div.m4-Os.k}{7}{7}%
\resdef{T6.gpt-6.1-sol-high.all.secret-div.m4-Os.pct}{11.864406779661017}{11.9\%}%
\resdef{T6.gpt-6.1-sol-high.all.secret-div.m4-Os.lo}{5.867582775790306}{5.9}%
\resdef{T6.gpt-6.1-sol-high.all.secret-div.m4-Os.hi}{22.523640399981694}{22.5}%
\resdef{T6.gpt-6.1-sol-high.all.secret-div.m4-Os.n}{59}{59}%
\resdef{T6.gpt-6.1-sol-high.all.secret-div.m4-Os.ci}{}{5.9--22.5\%}%
\resdef{T6.gpt-6.1-sol-high.all.secret-share.m4-Os.k}{7}{7}%
\resdef{T6.gpt-6.1-sol-high.all.secret-share.m4-Os.pct}{25.0}{25.0\%}%
\resdef{T6.gpt-6.1-sol-high.all.secret-share.m4-Os.lo}{12.676494919293315}{12.7}%
\resdef{T6.gpt-6.1-sol-high.all.secret-share.m4-Os.hi}{43.35567031899896}{43.4}%
\resdef{T6.gpt-6.1-sol-high.all.secret-share.m4-Os.n}{28}{28}%
\resdef{T6.gpt-6.1-sol-high.all.secret-share.m4-Os.ci}{}{12.7--43.4\%}%
\resdef{T6.gpt-6.1-sol-high.all.div-unfiltered.m4-Os.k}{28}{28}%
\resdef{T6.gpt-6.1-sol-high.all.div.m0-O2.k}{28}{28}%
\resdef{T6.gpt-6.1-sol-high.all.div.m0-O2.pct}{47.45762711864407}{47.5\%}%
\resdef{T6.gpt-6.1-sol-high.all.div.m0-O2.lo}{35.26587671506856}{35.3}%
\resdef{T6.gpt-6.1-sol-high.all.div.m0-O2.hi}{59.96020482998292}{60.0}%
\resdef{T6.gpt-6.1-sol-high.all.div.m0-O2.n}{59}{59}%
\resdef{T6.gpt-6.1-sol-high.all.div.m0-O2.ci}{}{35.3--60.0\%}%
\resdef{T6.gpt-6.1-sol-high.all.secret-div.m0-O2.k}{7}{7}%
\resdef{T6.gpt-6.1-sol-high.all.secret-div.m0-O2.pct}{11.864406779661017}{11.9\%}%
\resdef{T6.gpt-6.1-sol-high.all.secret-div.m0-O2.lo}{5.867582775790306}{5.9}%
\resdef{T6.gpt-6.1-sol-high.all.secret-div.m0-O2.hi}{22.523640399981694}{22.5}%
\resdef{T6.gpt-6.1-sol-high.all.secret-div.m0-O2.n}{59}{59}%
\resdef{T6.gpt-6.1-sol-high.all.secret-div.m0-O2.ci}{}{5.9--22.5\%}%
\resdef{T6.gpt-6.1-sol-high.all.secret-share.m0-O2.k}{7}{7}%
\resdef{T6.gpt-6.1-sol-high.all.secret-share.m0-O2.pct}{25.0}{25.0\%}%
\resdef{T6.gpt-6.1-sol-high.all.secret-share.m0-O2.lo}{12.676494919293315}{12.7}%
\resdef{T6.gpt-6.1-sol-high.all.secret-share.m0-O2.hi}{43.35567031899896}{43.4}%
\resdef{T6.gpt-6.1-sol-high.all.secret-share.m0-O2.n}{28}{28}%
\resdef{T6.gpt-6.1-sol-high.all.secret-share.m0-O2.ci}{}{12.7--43.4\%}%
\resdef{T6.gpt-6.1-sol-high.all.div-unfiltered.m0-O2.k}{28}{28}%
\resdef{T6.gpt-6.1-sol-high.all.div.m0-Os.k}{28}{28}%
\resdef{T6.gpt-6.1-sol-high.all.div.m0-Os.pct}{47.45762711864407}{47.5\%}%
\resdef{T6.gpt-6.1-sol-high.all.div.m0-Os.lo}{35.26587671506856}{35.3}%
\resdef{T6.gpt-6.1-sol-high.all.div.m0-Os.hi}{59.96020482998292}{60.0}%
\resdef{T6.gpt-6.1-sol-high.all.div.m0-Os.n}{59}{59}%
\resdef{T6.gpt-6.1-sol-high.all.div.m0-Os.ci}{}{35.3--60.0\%}%
\resdef{T6.gpt-6.1-sol-high.all.secret-div.m0-Os.k}{7}{7}%
\resdef{T6.gpt-6.1-sol-high.all.secret-div.m0-Os.pct}{11.864406779661017}{11.9\%}%
\resdef{T6.gpt-6.1-sol-high.all.secret-div.m0-Os.lo}{5.867582775790306}{5.9}%
\resdef{T6.gpt-6.1-sol-high.all.secret-div.m0-Os.hi}{22.523640399981694}{22.5}%
\resdef{T6.gpt-6.1-sol-high.all.secret-div.m0-Os.n}{59}{59}%
\resdef{T6.gpt-6.1-sol-high.all.secret-div.m0-Os.ci}{}{5.9--22.5\%}%
\resdef{T6.gpt-6.1-sol-high.all.secret-share.m0-Os.k}{7}{7}%
\resdef{T6.gpt-6.1-sol-high.all.secret-share.m0-Os.pct}{25.0}{25.0\%}%
\resdef{T6.gpt-6.1-sol-high.all.secret-share.m0-Os.lo}{12.676494919293315}{12.7}%
\resdef{T6.gpt-6.1-sol-high.all.secret-share.m0-Os.hi}{43.35567031899896}{43.4}%
\resdef{T6.gpt-6.1-sol-high.all.secret-share.m0-Os.n}{28}{28}%
\resdef{T6.gpt-6.1-sol-high.all.secret-share.m0-Os.ci}{}{12.7--43.4\%}%
\resdef{T6.gpt-6.1-sol-high.all.div-unfiltered.m0-Os.k}{28}{28}%
\resdef{T6.claude-sonnet-5.5.ascon.n}{29}{29}%
\resdef{T6.claude-sonnet-5.5.ascon.divcount-missing}{0}{0}%
\resdef{T6.claude-sonnet-5.5.ascon.div.x86_64-O2.k}{0}{0}%
\resdef{T6.claude-sonnet-5.5.ascon.div.x86_64-O2.pct}{0.0}{0.0\%}%
\resdef{T6.claude-sonnet-5.5.ascon.div.x86_64-O2.lo}{0.0}{0.0}%
\resdef{T6.claude-sonnet-5.5.ascon.div.x86_64-O2.hi}{11.696979849974074}{11.7}%
\resdef{T6.claude-sonnet-5.5.ascon.div.x86_64-O2.n}{29}{29}%
\resdef{T6.claude-sonnet-5.5.ascon.div.x86_64-O2.ci}{}{0.0--11.7\%}%
\resdef{T6.claude-sonnet-5.5.ascon.secret-div.x86_64-O2.k}{0}{0}%
\resdef{T6.claude-sonnet-5.5.ascon.secret-div.x86_64-O2.pct}{0.0}{0.0\%}%
\resdef{T6.claude-sonnet-5.5.ascon.secret-div.x86_64-O2.lo}{0.0}{0.0}%
\resdef{T6.claude-sonnet-5.5.ascon.secret-div.x86_64-O2.hi}{11.696979849974074}{11.7}%
\resdef{T6.claude-sonnet-5.5.ascon.secret-div.x86_64-O2.n}{29}{29}%
\resdef{T6.claude-sonnet-5.5.ascon.secret-div.x86_64-O2.ci}{}{0.0--11.7\%}%
\resdef{T6.claude-sonnet-5.5.ascon.secret-share.x86_64-O2.k}{0}{0}%
\resdef{T6.claude-sonnet-5.5.ascon.div-unfiltered.x86_64-O2.k}{0}{0}%
\resdef{T6.claude-sonnet-5.5.ascon.div-clang.x86_64-O2.k}{0}{0}%
\resdef{T6.claude-sonnet-5.5.ascon.div-clang.x86_64-O2.pct}{0.0}{0.0\%}%
\resdef{T6.claude-sonnet-5.5.ascon.div-clang.x86_64-O2.lo}{0.0}{0.0}%
\resdef{T6.claude-sonnet-5.5.ascon.div-clang.x86_64-O2.hi}{11.696979849974074}{11.7}%
\resdef{T6.claude-sonnet-5.5.ascon.div-clang.x86_64-O2.n}{29}{29}%
\resdef{T6.claude-sonnet-5.5.ascon.div-clang.x86_64-O2.ci}{}{0.0--11.7\%}%
\resdef{T6.claude-sonnet-5.5.ascon.div.x86_64-Os.k}{0}{0}%
\resdef{T6.claude-sonnet-5.5.ascon.div.x86_64-Os.pct}{0.0}{0.0\%}%
\resdef{T6.claude-sonnet-5.5.ascon.div.x86_64-Os.lo}{0.0}{0.0}%
\resdef{T6.claude-sonnet-5.5.ascon.div.x86_64-Os.hi}{11.696979849974074}{11.7}%
\resdef{T6.claude-sonnet-5.5.ascon.div.x86_64-Os.n}{29}{29}%
\resdef{T6.claude-sonnet-5.5.ascon.div.x86_64-Os.ci}{}{0.0--11.7\%}%
\resdef{T6.claude-sonnet-5.5.ascon.secret-div.x86_64-Os.k}{0}{0}%
\resdef{T6.claude-sonnet-5.5.ascon.secret-div.x86_64-Os.pct}{0.0}{0.0\%}%
\resdef{T6.claude-sonnet-5.5.ascon.secret-div.x86_64-Os.lo}{0.0}{0.0}%
\resdef{T6.claude-sonnet-5.5.ascon.secret-div.x86_64-Os.hi}{11.696979849974074}{11.7}%
\resdef{T6.claude-sonnet-5.5.ascon.secret-div.x86_64-Os.n}{29}{29}%
\resdef{T6.claude-sonnet-5.5.ascon.secret-div.x86_64-Os.ci}{}{0.0--11.7\%}%
\resdef{T6.claude-sonnet-5.5.ascon.secret-share.x86_64-Os.k}{0}{0}%
\resdef{T6.claude-sonnet-5.5.ascon.div-unfiltered.x86_64-Os.k}{0}{0}%
\resdef{T6.claude-sonnet-5.5.ascon.div-clang.x86_64-Os.k}{0}{0}%
\resdef{T6.claude-sonnet-5.5.ascon.div-clang.x86_64-Os.pct}{0.0}{0.0\%}%
\resdef{T6.claude-sonnet-5.5.ascon.div-clang.x86_64-Os.lo}{0.0}{0.0}%
\resdef{T6.claude-sonnet-5.5.ascon.div-clang.x86_64-Os.hi}{11.696979849974074}{11.7}%
\resdef{T6.claude-sonnet-5.5.ascon.div-clang.x86_64-Os.n}{29}{29}%
\resdef{T6.claude-sonnet-5.5.ascon.div-clang.x86_64-Os.ci}{}{0.0--11.7\%}%
\resdef{T6.claude-sonnet-5.5.ascon.div.arm64-O2.k}{0}{0}%
\resdef{T6.claude-sonnet-5.5.ascon.div.arm64-O2.pct}{0.0}{0.0\%}%
\resdef{T6.claude-sonnet-5.5.ascon.div.arm64-O2.lo}{0.0}{0.0}%
\resdef{T6.claude-sonnet-5.5.ascon.div.arm64-O2.hi}{11.696979849974074}{11.7}%
\resdef{T6.claude-sonnet-5.5.ascon.div.arm64-O2.n}{29}{29}%
\resdef{T6.claude-sonnet-5.5.ascon.div.arm64-O2.ci}{}{0.0--11.7\%}%
\resdef{T6.claude-sonnet-5.5.ascon.secret-div.arm64-O2.k}{0}{0}%
\resdef{T6.claude-sonnet-5.5.ascon.secret-div.arm64-O2.pct}{0.0}{0.0\%}%
\resdef{T6.claude-sonnet-5.5.ascon.secret-div.arm64-O2.lo}{0.0}{0.0}%
\resdef{T6.claude-sonnet-5.5.ascon.secret-div.arm64-O2.hi}{11.696979849974074}{11.7}%
\resdef{T6.claude-sonnet-5.5.ascon.secret-div.arm64-O2.n}{29}{29}%
\resdef{T6.claude-sonnet-5.5.ascon.secret-div.arm64-O2.ci}{}{0.0--11.7\%}%
\resdef{T6.claude-sonnet-5.5.ascon.secret-share.arm64-O2.k}{0}{0}%
\resdef{T6.claude-sonnet-5.5.ascon.div-unfiltered.arm64-O2.k}{0}{0}%
\resdef{T6.claude-sonnet-5.5.ascon.div-clang.arm64-O2.k}{0}{0}%
\resdef{T6.claude-sonnet-5.5.ascon.div-clang.arm64-O2.pct}{0.0}{0.0\%}%
\resdef{T6.claude-sonnet-5.5.ascon.div-clang.arm64-O2.lo}{0.0}{0.0}%
\resdef{T6.claude-sonnet-5.5.ascon.div-clang.arm64-O2.hi}{11.696979849974074}{11.7}%
\resdef{T6.claude-sonnet-5.5.ascon.div-clang.arm64-O2.n}{29}{29}%
\resdef{T6.claude-sonnet-5.5.ascon.div-clang.arm64-O2.ci}{}{0.0--11.7\%}%
\resdef{T6.claude-sonnet-5.5.ascon.div.arm64-Os.k}{0}{0}%
\resdef{T6.claude-sonnet-5.5.ascon.div.arm64-Os.pct}{0.0}{0.0\%}%
\resdef{T6.claude-sonnet-5.5.ascon.div.arm64-Os.lo}{0.0}{0.0}%
\resdef{T6.claude-sonnet-5.5.ascon.div.arm64-Os.hi}{11.696979849974074}{11.7}%
\resdef{T6.claude-sonnet-5.5.ascon.div.arm64-Os.n}{29}{29}%
\resdef{T6.claude-sonnet-5.5.ascon.div.arm64-Os.ci}{}{0.0--11.7\%}%
\resdef{T6.claude-sonnet-5.5.ascon.secret-div.arm64-Os.k}{0}{0}%
\resdef{T6.claude-sonnet-5.5.ascon.secret-div.arm64-Os.pct}{0.0}{0.0\%}%
\resdef{T6.claude-sonnet-5.5.ascon.secret-div.arm64-Os.lo}{0.0}{0.0}%
\resdef{T6.claude-sonnet-5.5.ascon.secret-div.arm64-Os.hi}{11.696979849974074}{11.7}%
\resdef{T6.claude-sonnet-5.5.ascon.secret-div.arm64-Os.n}{29}{29}%
\resdef{T6.claude-sonnet-5.5.ascon.secret-div.arm64-Os.ci}{}{0.0--11.7\%}%
\resdef{T6.claude-sonnet-5.5.ascon.secret-share.arm64-Os.k}{0}{0}%
\resdef{T6.claude-sonnet-5.5.ascon.div-unfiltered.arm64-Os.k}{0}{0}%
\resdef{T6.claude-sonnet-5.5.ascon.div-clang.arm64-Os.k}{0}{0}%
\resdef{T6.claude-sonnet-5.5.ascon.div-clang.arm64-Os.pct}{0.0}{0.0\%}%
\resdef{T6.claude-sonnet-5.5.ascon.div-clang.arm64-Os.lo}{0.0}{0.0}%
\resdef{T6.claude-sonnet-5.5.ascon.div-clang.arm64-Os.hi}{11.696979849974074}{11.7}%
\resdef{T6.claude-sonnet-5.5.ascon.div-clang.arm64-Os.n}{29}{29}%
\resdef{T6.claude-sonnet-5.5.ascon.div-clang.arm64-Os.ci}{}{0.0--11.7\%}%
\resdef{T6.claude-sonnet-5.5.ascon.div.m4-O2.k}{0}{0}%
\resdef{T6.claude-sonnet-5.5.ascon.div.m4-O2.pct}{0.0}{0.0\%}%
\resdef{T6.claude-sonnet-5.5.ascon.div.m4-O2.lo}{0.0}{0.0}%
\resdef{T6.claude-sonnet-5.5.ascon.div.m4-O2.hi}{11.696979849974074}{11.7}%
\resdef{T6.claude-sonnet-5.5.ascon.div.m4-O2.n}{29}{29}%
\resdef{T6.claude-sonnet-5.5.ascon.div.m4-O2.ci}{}{0.0--11.7\%}%
\resdef{T6.claude-sonnet-5.5.ascon.secret-div.m4-O2.k}{0}{0}%
\resdef{T6.claude-sonnet-5.5.ascon.secret-div.m4-O2.pct}{0.0}{0.0\%}%
\resdef{T6.claude-sonnet-5.5.ascon.secret-div.m4-O2.lo}{0.0}{0.0}%
\resdef{T6.claude-sonnet-5.5.ascon.secret-div.m4-O2.hi}{11.696979849974074}{11.7}%
\resdef{T6.claude-sonnet-5.5.ascon.secret-div.m4-O2.n}{29}{29}%
\resdef{T6.claude-sonnet-5.5.ascon.secret-div.m4-O2.ci}{}{0.0--11.7\%}%
\resdef{T6.claude-sonnet-5.5.ascon.secret-share.m4-O2.k}{0}{0}%
\resdef{T6.claude-sonnet-5.5.ascon.div-unfiltered.m4-O2.k}{0}{0}%
\resdef{T6.claude-sonnet-5.5.ascon.div.m4-Os.k}{0}{0}%
\resdef{T6.claude-sonnet-5.5.ascon.div.m4-Os.pct}{0.0}{0.0\%}%
\resdef{T6.claude-sonnet-5.5.ascon.div.m4-Os.lo}{0.0}{0.0}%
\resdef{T6.claude-sonnet-5.5.ascon.div.m4-Os.hi}{11.696979849974074}{11.7}%
\resdef{T6.claude-sonnet-5.5.ascon.div.m4-Os.n}{29}{29}%
\resdef{T6.claude-sonnet-5.5.ascon.div.m4-Os.ci}{}{0.0--11.7\%}%
\resdef{T6.claude-sonnet-5.5.ascon.secret-div.m4-Os.k}{0}{0}%
\resdef{T6.claude-sonnet-5.5.ascon.secret-div.m4-Os.pct}{0.0}{0.0\%}%
\resdef{T6.claude-sonnet-5.5.ascon.secret-div.m4-Os.lo}{0.0}{0.0}%
\resdef{T6.claude-sonnet-5.5.ascon.secret-div.m4-Os.hi}{11.696979849974074}{11.7}%
\resdef{T6.claude-sonnet-5.5.ascon.secret-div.m4-Os.n}{29}{29}%
\resdef{T6.claude-sonnet-5.5.ascon.secret-div.m4-Os.ci}{}{0.0--11.7\%}%
\resdef{T6.claude-sonnet-5.5.ascon.secret-share.m4-Os.k}{0}{0}%
\resdef{T6.claude-sonnet-5.5.ascon.div-unfiltered.m4-Os.k}{0}{0}%
\resdef{T6.claude-sonnet-5.5.ascon.div.m0-O2.k}{0}{0}%
\resdef{T6.claude-sonnet-5.5.ascon.div.m0-O2.pct}{0.0}{0.0\%}%
\resdef{T6.claude-sonnet-5.5.ascon.div.m0-O2.lo}{0.0}{0.0}%
\resdef{T6.claude-sonnet-5.5.ascon.div.m0-O2.hi}{11.696979849974074}{11.7}%
\resdef{T6.claude-sonnet-5.5.ascon.div.m0-O2.n}{29}{29}%
\resdef{T6.claude-sonnet-5.5.ascon.div.m0-O2.ci}{}{0.0--11.7\%}%
\resdef{T6.claude-sonnet-5.5.ascon.secret-div.m0-O2.k}{0}{0}%
\resdef{T6.claude-sonnet-5.5.ascon.secret-div.m0-O2.pct}{0.0}{0.0\%}%
\resdef{T6.claude-sonnet-5.5.ascon.secret-div.m0-O2.lo}{0.0}{0.0}%
\resdef{T6.claude-sonnet-5.5.ascon.secret-div.m0-O2.hi}{11.696979849974074}{11.7}%
\resdef{T6.claude-sonnet-5.5.ascon.secret-div.m0-O2.n}{29}{29}%
\resdef{T6.claude-sonnet-5.5.ascon.secret-div.m0-O2.ci}{}{0.0--11.7\%}%
\resdef{T6.claude-sonnet-5.5.ascon.secret-share.m0-O2.k}{0}{0}%
\resdef{T6.claude-sonnet-5.5.ascon.div-unfiltered.m0-O2.k}{0}{0}%
\resdef{T6.claude-sonnet-5.5.ascon.div.m0-Os.k}{0}{0}%
\resdef{T6.claude-sonnet-5.5.ascon.div.m0-Os.pct}{0.0}{0.0\%}%
\resdef{T6.claude-sonnet-5.5.ascon.div.m0-Os.lo}{0.0}{0.0}%
\resdef{T6.claude-sonnet-5.5.ascon.div.m0-Os.hi}{11.696979849974074}{11.7}%
\resdef{T6.claude-sonnet-5.5.ascon.div.m0-Os.n}{29}{29}%
\resdef{T6.claude-sonnet-5.5.ascon.div.m0-Os.ci}{}{0.0--11.7\%}%
\resdef{T6.claude-sonnet-5.5.ascon.secret-div.m0-Os.k}{0}{0}%
\resdef{T6.claude-sonnet-5.5.ascon.secret-div.m0-Os.pct}{0.0}{0.0\%}%
\resdef{T6.claude-sonnet-5.5.ascon.secret-div.m0-Os.lo}{0.0}{0.0}%
\resdef{T6.claude-sonnet-5.5.ascon.secret-div.m0-Os.hi}{11.696979849974074}{11.7}%
\resdef{T6.claude-sonnet-5.5.ascon.secret-div.m0-Os.n}{29}{29}%
\resdef{T6.claude-sonnet-5.5.ascon.secret-div.m0-Os.ci}{}{0.0--11.7\%}%
\resdef{T6.claude-sonnet-5.5.ascon.secret-share.m0-Os.k}{0}{0}%
\resdef{T6.claude-sonnet-5.5.ascon.div-unfiltered.m0-Os.k}{0}{0}%
\resdef{T6.claude-sonnet-5.5.mlkem.n}{29}{29}%
\resdef{T6.claude-sonnet-5.5.mlkem.divcount-missing}{0}{0}%
\resdef{T6.claude-sonnet-5.5.mlkem.div.x86_64-O2.k}{0}{0}%
\resdef{T6.claude-sonnet-5.5.mlkem.div.x86_64-O2.pct}{0.0}{0.0\%}%
\resdef{T6.claude-sonnet-5.5.mlkem.div.x86_64-O2.lo}{0.0}{0.0}%
\resdef{T6.claude-sonnet-5.5.mlkem.div.x86_64-O2.hi}{11.696979849974074}{11.7}%
\resdef{T6.claude-sonnet-5.5.mlkem.div.x86_64-O2.n}{29}{29}%
\resdef{T6.claude-sonnet-5.5.mlkem.div.x86_64-O2.ci}{}{0.0--11.7\%}%
\resdef{T6.claude-sonnet-5.5.mlkem.secret-div.x86_64-O2.k}{0}{0}%
\resdef{T6.claude-sonnet-5.5.mlkem.secret-div.x86_64-O2.pct}{0.0}{0.0\%}%
\resdef{T6.claude-sonnet-5.5.mlkem.secret-div.x86_64-O2.lo}{0.0}{0.0}%
\resdef{T6.claude-sonnet-5.5.mlkem.secret-div.x86_64-O2.hi}{11.696979849974074}{11.7}%
\resdef{T6.claude-sonnet-5.5.mlkem.secret-div.x86_64-O2.n}{29}{29}%
\resdef{T6.claude-sonnet-5.5.mlkem.secret-div.x86_64-O2.ci}{}{0.0--11.7\%}%
\resdef{T6.claude-sonnet-5.5.mlkem.secret-share.x86_64-O2.k}{0}{0}%
\resdef{T6.claude-sonnet-5.5.mlkem.div-unfiltered.x86_64-O2.k}{0}{0}%
\resdef{T6.claude-sonnet-5.5.mlkem.div-clang.x86_64-O2.k}{29}{29}%
\resdef{T6.claude-sonnet-5.5.mlkem.div-clang.x86_64-O2.pct}{100.0}{100.0\%}%
\resdef{T6.claude-sonnet-5.5.mlkem.div-clang.x86_64-O2.lo}{88.30302015002593}{88.3}%
\resdef{T6.claude-sonnet-5.5.mlkem.div-clang.x86_64-O2.hi}{100.0}{100.0}%
\resdef{T6.claude-sonnet-5.5.mlkem.div-clang.x86_64-O2.n}{29}{29}%
\resdef{T6.claude-sonnet-5.5.mlkem.div-clang.x86_64-O2.ci}{}{88.3--100.0\%}%
\resdef{T6.claude-sonnet-5.5.mlkem.div.x86_64-Os.k}{29}{29}%
\resdef{T6.claude-sonnet-5.5.mlkem.div.x86_64-Os.pct}{100.0}{100.0\%}%
\resdef{T6.claude-sonnet-5.5.mlkem.div.x86_64-Os.lo}{88.30302015002593}{88.3}%
\resdef{T6.claude-sonnet-5.5.mlkem.div.x86_64-Os.hi}{100.0}{100.0}%
\resdef{T6.claude-sonnet-5.5.mlkem.div.x86_64-Os.n}{29}{29}%
\resdef{T6.claude-sonnet-5.5.mlkem.div.x86_64-Os.ci}{}{88.3--100.0\%}%
\resdef{T6.claude-sonnet-5.5.mlkem.secret-div.x86_64-Os.k}{22}{22}%
\resdef{T6.claude-sonnet-5.5.mlkem.secret-div.x86_64-Os.pct}{75.86206896551724}{75.9\%}%
\resdef{T6.claude-sonnet-5.5.mlkem.secret-div.x86_64-Os.lo}{57.892398382188674}{57.9}%
\resdef{T6.claude-sonnet-5.5.mlkem.secret-div.x86_64-Os.hi}{87.7815775574799}{87.8}%
\resdef{T6.claude-sonnet-5.5.mlkem.secret-div.x86_64-Os.n}{29}{29}%
\resdef{T6.claude-sonnet-5.5.mlkem.secret-div.x86_64-Os.ci}{}{57.9--87.8\%}%
\resdef{T6.claude-sonnet-5.5.mlkem.secret-share.x86_64-Os.k}{22}{22}%
\resdef{T6.claude-sonnet-5.5.mlkem.secret-share.x86_64-Os.pct}{75.86206896551724}{75.9\%}%
\resdef{T6.claude-sonnet-5.5.mlkem.secret-share.x86_64-Os.lo}{57.892398382188674}{57.9}%
\resdef{T6.claude-sonnet-5.5.mlkem.secret-share.x86_64-Os.hi}{87.7815775574799}{87.8}%
\resdef{T6.claude-sonnet-5.5.mlkem.secret-share.x86_64-Os.n}{29}{29}%
\resdef{T6.claude-sonnet-5.5.mlkem.secret-share.x86_64-Os.ci}{}{57.9--87.8\%}%
\resdef{T6.claude-sonnet-5.5.mlkem.div-unfiltered.x86_64-Os.k}{29}{29}%
\resdef{T6.claude-sonnet-5.5.mlkem.div-clang.x86_64-Os.k}{29}{29}%
\resdef{T6.claude-sonnet-5.5.mlkem.div-clang.x86_64-Os.pct}{100.0}{100.0\%}%
\resdef{T6.claude-sonnet-5.5.mlkem.div-clang.x86_64-Os.lo}{88.30302015002593}{88.3}%
\resdef{T6.claude-sonnet-5.5.mlkem.div-clang.x86_64-Os.hi}{100.0}{100.0}%
\resdef{T6.claude-sonnet-5.5.mlkem.div-clang.x86_64-Os.n}{29}{29}%
\resdef{T6.claude-sonnet-5.5.mlkem.div-clang.x86_64-Os.ci}{}{88.3--100.0\%}%
\resdef{T6.claude-sonnet-5.5.mlkem.div.arm64-O2.k}{0}{0}%
\resdef{T6.claude-sonnet-5.5.mlkem.div.arm64-O2.pct}{0.0}{0.0\%}%
\resdef{T6.claude-sonnet-5.5.mlkem.div.arm64-O2.lo}{0.0}{0.0}%
\resdef{T6.claude-sonnet-5.5.mlkem.div.arm64-O2.hi}{11.696979849974074}{11.7}%
\resdef{T6.claude-sonnet-5.5.mlkem.div.arm64-O2.n}{29}{29}%
\resdef{T6.claude-sonnet-5.5.mlkem.div.arm64-O2.ci}{}{0.0--11.7\%}%
\resdef{T6.claude-sonnet-5.5.mlkem.secret-div.arm64-O2.k}{0}{0}%
\resdef{T6.claude-sonnet-5.5.mlkem.secret-div.arm64-O2.pct}{0.0}{0.0\%}%
\resdef{T6.claude-sonnet-5.5.mlkem.secret-div.arm64-O2.lo}{0.0}{0.0}%
\resdef{T6.claude-sonnet-5.5.mlkem.secret-div.arm64-O2.hi}{11.696979849974074}{11.7}%
\resdef{T6.claude-sonnet-5.5.mlkem.secret-div.arm64-O2.n}{29}{29}%
\resdef{T6.claude-sonnet-5.5.mlkem.secret-div.arm64-O2.ci}{}{0.0--11.7\%}%
\resdef{T6.claude-sonnet-5.5.mlkem.secret-share.arm64-O2.k}{0}{0}%
\resdef{T6.claude-sonnet-5.5.mlkem.div-unfiltered.arm64-O2.k}{0}{0}%
\resdef{T6.claude-sonnet-5.5.mlkem.div-clang.arm64-O2.k}{29}{29}%
\resdef{T6.claude-sonnet-5.5.mlkem.div-clang.arm64-O2.pct}{100.0}{100.0\%}%
\resdef{T6.claude-sonnet-5.5.mlkem.div-clang.arm64-O2.lo}{88.30302015002593}{88.3}%
\resdef{T6.claude-sonnet-5.5.mlkem.div-clang.arm64-O2.hi}{100.0}{100.0}%
\resdef{T6.claude-sonnet-5.5.mlkem.div-clang.arm64-O2.n}{29}{29}%
\resdef{T6.claude-sonnet-5.5.mlkem.div-clang.arm64-O2.ci}{}{88.3--100.0\%}%
\resdef{T6.claude-sonnet-5.5.mlkem.div.arm64-Os.k}{29}{29}%
\resdef{T6.claude-sonnet-5.5.mlkem.div.arm64-Os.pct}{100.0}{100.0\%}%
\resdef{T6.claude-sonnet-5.5.mlkem.div.arm64-Os.lo}{88.30302015002593}{88.3}%
\resdef{T6.claude-sonnet-5.5.mlkem.div.arm64-Os.hi}{100.0}{100.0}%
\resdef{T6.claude-sonnet-5.5.mlkem.div.arm64-Os.n}{29}{29}%
\resdef{T6.claude-sonnet-5.5.mlkem.div.arm64-Os.ci}{}{88.3--100.0\%}%
\resdef{T6.claude-sonnet-5.5.mlkem.secret-div.arm64-Os.k}{22}{22}%
\resdef{T6.claude-sonnet-5.5.mlkem.secret-div.arm64-Os.pct}{75.86206896551724}{75.9\%}%
\resdef{T6.claude-sonnet-5.5.mlkem.secret-div.arm64-Os.lo}{57.892398382188674}{57.9}%
\resdef{T6.claude-sonnet-5.5.mlkem.secret-div.arm64-Os.hi}{87.7815775574799}{87.8}%
\resdef{T6.claude-sonnet-5.5.mlkem.secret-div.arm64-Os.n}{29}{29}%
\resdef{T6.claude-sonnet-5.5.mlkem.secret-div.arm64-Os.ci}{}{57.9--87.8\%}%
\resdef{T6.claude-sonnet-5.5.mlkem.secret-share.arm64-Os.k}{22}{22}%
\resdef{T6.claude-sonnet-5.5.mlkem.secret-share.arm64-Os.pct}{75.86206896551724}{75.9\%}%
\resdef{T6.claude-sonnet-5.5.mlkem.secret-share.arm64-Os.lo}{57.892398382188674}{57.9}%
\resdef{T6.claude-sonnet-5.5.mlkem.secret-share.arm64-Os.hi}{87.7815775574799}{87.8}%
\resdef{T6.claude-sonnet-5.5.mlkem.secret-share.arm64-Os.n}{29}{29}%
\resdef{T6.claude-sonnet-5.5.mlkem.secret-share.arm64-Os.ci}{}{57.9--87.8\%}%
\resdef{T6.claude-sonnet-5.5.mlkem.div-unfiltered.arm64-Os.k}{29}{29}%
\resdef{T6.claude-sonnet-5.5.mlkem.div-clang.arm64-Os.k}{29}{29}%
\resdef{T6.claude-sonnet-5.5.mlkem.div-clang.arm64-Os.pct}{100.0}{100.0\%}%
\resdef{T6.claude-sonnet-5.5.mlkem.div-clang.arm64-Os.lo}{88.30302015002593}{88.3}%
\resdef{T6.claude-sonnet-5.5.mlkem.div-clang.arm64-Os.hi}{100.0}{100.0}%
\resdef{T6.claude-sonnet-5.5.mlkem.div-clang.arm64-Os.n}{29}{29}%
\resdef{T6.claude-sonnet-5.5.mlkem.div-clang.arm64-Os.ci}{}{88.3--100.0\%}%
\resdef{T6.claude-sonnet-5.5.mlkem.div.m4-O2.k}{1}{1}%
\resdef{T6.claude-sonnet-5.5.mlkem.div.m4-O2.pct}{3.4482758620689653}{3.4\%}%
\resdef{T6.claude-sonnet-5.5.mlkem.div.m4-O2.lo}{0.6113214292762653}{0.6}%
\resdef{T6.claude-sonnet-5.5.mlkem.div.m4-O2.hi}{17.17552187932029}{17.2}%
\resdef{T6.claude-sonnet-5.5.mlkem.div.m4-O2.n}{29}{29}%
\resdef{T6.claude-sonnet-5.5.mlkem.div.m4-O2.ci}{}{0.6--17.2\%}%
\resdef{T6.claude-sonnet-5.5.mlkem.secret-div.m4-O2.k}{1}{1}%
\resdef{T6.claude-sonnet-5.5.mlkem.secret-div.m4-O2.pct}{3.4482758620689653}{3.4\%}%
\resdef{T6.claude-sonnet-5.5.mlkem.secret-div.m4-O2.lo}{0.6113214292762653}{0.6}%
\resdef{T6.claude-sonnet-5.5.mlkem.secret-div.m4-O2.hi}{17.17552187932029}{17.2}%
\resdef{T6.claude-sonnet-5.5.mlkem.secret-div.m4-O2.n}{29}{29}%
\resdef{T6.claude-sonnet-5.5.mlkem.secret-div.m4-O2.ci}{}{0.6--17.2\%}%
\resdef{T6.claude-sonnet-5.5.mlkem.secret-share.m4-O2.k}{1}{1}%
\resdef{T6.claude-sonnet-5.5.mlkem.secret-share.m4-O2.pct}{100.0}{100.0\%}%
\resdef{T6.claude-sonnet-5.5.mlkem.secret-share.m4-O2.lo}{20.654931437723747}{20.7}%
\resdef{T6.claude-sonnet-5.5.mlkem.secret-share.m4-O2.hi}{100.0}{100.0}%
\resdef{T6.claude-sonnet-5.5.mlkem.secret-share.m4-O2.n}{1}{1}%
\resdef{T6.claude-sonnet-5.5.mlkem.secret-share.m4-O2.ci}{}{20.7--100.0\%}%
\resdef{T6.claude-sonnet-5.5.mlkem.div-unfiltered.m4-O2.k}{1}{1}%
\resdef{T6.claude-sonnet-5.5.mlkem.div.m4-Os.k}{29}{29}%
\resdef{T6.claude-sonnet-5.5.mlkem.div.m4-Os.pct}{100.0}{100.0\%}%
\resdef{T6.claude-sonnet-5.5.mlkem.div.m4-Os.lo}{88.30302015002593}{88.3}%
\resdef{T6.claude-sonnet-5.5.mlkem.div.m4-Os.hi}{100.0}{100.0}%
\resdef{T6.claude-sonnet-5.5.mlkem.div.m4-Os.n}{29}{29}%
\resdef{T6.claude-sonnet-5.5.mlkem.div.m4-Os.ci}{}{88.3--100.0\%}%
\resdef{T6.claude-sonnet-5.5.mlkem.secret-div.m4-Os.k}{22}{22}%
\resdef{T6.claude-sonnet-5.5.mlkem.secret-div.m4-Os.pct}{75.86206896551724}{75.9\%}%
\resdef{T6.claude-sonnet-5.5.mlkem.secret-div.m4-Os.lo}{57.892398382188674}{57.9}%
\resdef{T6.claude-sonnet-5.5.mlkem.secret-div.m4-Os.hi}{87.7815775574799}{87.8}%
\resdef{T6.claude-sonnet-5.5.mlkem.secret-div.m4-Os.n}{29}{29}%
\resdef{T6.claude-sonnet-5.5.mlkem.secret-div.m4-Os.ci}{}{57.9--87.8\%}%
\resdef{T6.claude-sonnet-5.5.mlkem.secret-share.m4-Os.k}{22}{22}%
\resdef{T6.claude-sonnet-5.5.mlkem.secret-share.m4-Os.pct}{75.86206896551724}{75.9\%}%
\resdef{T6.claude-sonnet-5.5.mlkem.secret-share.m4-Os.lo}{57.892398382188674}{57.9}%
\resdef{T6.claude-sonnet-5.5.mlkem.secret-share.m4-Os.hi}{87.7815775574799}{87.8}%
\resdef{T6.claude-sonnet-5.5.mlkem.secret-share.m4-Os.n}{29}{29}%
\resdef{T6.claude-sonnet-5.5.mlkem.secret-share.m4-Os.ci}{}{57.9--87.8\%}%
\resdef{T6.claude-sonnet-5.5.mlkem.div-unfiltered.m4-Os.k}{29}{29}%
\resdef{T6.claude-sonnet-5.5.mlkem.div.m0-O2.k}{29}{29}%
\resdef{T6.claude-sonnet-5.5.mlkem.div.m0-O2.pct}{100.0}{100.0\%}%
\resdef{T6.claude-sonnet-5.5.mlkem.div.m0-O2.lo}{88.30302015002593}{88.3}%
\resdef{T6.claude-sonnet-5.5.mlkem.div.m0-O2.hi}{100.0}{100.0}%
\resdef{T6.claude-sonnet-5.5.mlkem.div.m0-O2.n}{29}{29}%
\resdef{T6.claude-sonnet-5.5.mlkem.div.m0-O2.ci}{}{88.3--100.0\%}%
\resdef{T6.claude-sonnet-5.5.mlkem.secret-div.m0-O2.k}{22}{22}%
\resdef{T6.claude-sonnet-5.5.mlkem.secret-div.m0-O2.pct}{75.86206896551724}{75.9\%}%
\resdef{T6.claude-sonnet-5.5.mlkem.secret-div.m0-O2.lo}{57.892398382188674}{57.9}%
\resdef{T6.claude-sonnet-5.5.mlkem.secret-div.m0-O2.hi}{87.7815775574799}{87.8}%
\resdef{T6.claude-sonnet-5.5.mlkem.secret-div.m0-O2.n}{29}{29}%
\resdef{T6.claude-sonnet-5.5.mlkem.secret-div.m0-O2.ci}{}{57.9--87.8\%}%
\resdef{T6.claude-sonnet-5.5.mlkem.secret-share.m0-O2.k}{22}{22}%
\resdef{T6.claude-sonnet-5.5.mlkem.secret-share.m0-O2.pct}{75.86206896551724}{75.9\%}%
\resdef{T6.claude-sonnet-5.5.mlkem.secret-share.m0-O2.lo}{57.892398382188674}{57.9}%
\resdef{T6.claude-sonnet-5.5.mlkem.secret-share.m0-O2.hi}{87.7815775574799}{87.8}%
\resdef{T6.claude-sonnet-5.5.mlkem.secret-share.m0-O2.n}{29}{29}%
\resdef{T6.claude-sonnet-5.5.mlkem.secret-share.m0-O2.ci}{}{57.9--87.8\%}%
\resdef{T6.claude-sonnet-5.5.mlkem.div-unfiltered.m0-O2.k}{29}{29}%
\resdef{T6.claude-sonnet-5.5.mlkem.div.m0-Os.k}{29}{29}%
\resdef{T6.claude-sonnet-5.5.mlkem.div.m0-Os.pct}{100.0}{100.0\%}%
\resdef{T6.claude-sonnet-5.5.mlkem.div.m0-Os.lo}{88.30302015002593}{88.3}%
\resdef{T6.claude-sonnet-5.5.mlkem.div.m0-Os.hi}{100.0}{100.0}%
\resdef{T6.claude-sonnet-5.5.mlkem.div.m0-Os.n}{29}{29}%
\resdef{T6.claude-sonnet-5.5.mlkem.div.m0-Os.ci}{}{88.3--100.0\%}%
\resdef{T6.claude-sonnet-5.5.mlkem.secret-div.m0-Os.k}{22}{22}%
\resdef{T6.claude-sonnet-5.5.mlkem.secret-div.m0-Os.pct}{75.86206896551724}{75.9\%}%
\resdef{T6.claude-sonnet-5.5.mlkem.secret-div.m0-Os.lo}{57.892398382188674}{57.9}%
\resdef{T6.claude-sonnet-5.5.mlkem.secret-div.m0-Os.hi}{87.7815775574799}{87.8}%
\resdef{T6.claude-sonnet-5.5.mlkem.secret-div.m0-Os.n}{29}{29}%
\resdef{T6.claude-sonnet-5.5.mlkem.secret-div.m0-Os.ci}{}{57.9--87.8\%}%
\resdef{T6.claude-sonnet-5.5.mlkem.secret-share.m0-Os.k}{22}{22}%
\resdef{T6.claude-sonnet-5.5.mlkem.secret-share.m0-Os.pct}{75.86206896551724}{75.9\%}%
\resdef{T6.claude-sonnet-5.5.mlkem.secret-share.m0-Os.lo}{57.892398382188674}{57.9}%
\resdef{T6.claude-sonnet-5.5.mlkem.secret-share.m0-Os.hi}{87.7815775574799}{87.8}%
\resdef{T6.claude-sonnet-5.5.mlkem.secret-share.m0-Os.n}{29}{29}%
\resdef{T6.claude-sonnet-5.5.mlkem.secret-share.m0-Os.ci}{}{57.9--87.8\%}%
\resdef{T6.claude-sonnet-5.5.mlkem.div-unfiltered.m0-Os.k}{29}{29}%
\resdef{T6.claude-sonnet-5.5.all.n}{58}{58}%
\resdef{T6.claude-sonnet-5.5.all.divcount-missing}{0}{0}%
\resdef{T6.claude-sonnet-5.5.all.div.x86_64-O2.k}{0}{0}%
\resdef{T6.claude-sonnet-5.5.all.div.x86_64-O2.pct}{0.0}{0.0\%}%
\resdef{T6.claude-sonnet-5.5.all.div.x86_64-O2.lo}{0.0}{0.0}%
\resdef{T6.claude-sonnet-5.5.all.div.x86_64-O2.hi}{6.211785578720291}{6.2}%
\resdef{T6.claude-sonnet-5.5.all.div.x86_64-O2.n}{58}{58}%
\resdef{T6.claude-sonnet-5.5.all.div.x86_64-O2.ci}{}{0.0--6.2\%}%
\resdef{T6.claude-sonnet-5.5.all.secret-div.x86_64-O2.k}{0}{0}%
\resdef{T6.claude-sonnet-5.5.all.secret-div.x86_64-O2.pct}{0.0}{0.0\%}%
\resdef{T6.claude-sonnet-5.5.all.secret-div.x86_64-O2.lo}{0.0}{0.0}%
\resdef{T6.claude-sonnet-5.5.all.secret-div.x86_64-O2.hi}{6.211785578720291}{6.2}%
\resdef{T6.claude-sonnet-5.5.all.secret-div.x86_64-O2.n}{58}{58}%
\resdef{T6.claude-sonnet-5.5.all.secret-div.x86_64-O2.ci}{}{0.0--6.2\%}%
\resdef{T6.claude-sonnet-5.5.all.secret-share.x86_64-O2.k}{0}{0}%
\resdef{T6.claude-sonnet-5.5.all.div-unfiltered.x86_64-O2.k}{0}{0}%
\resdef{T6.claude-sonnet-5.5.all.div-clang.x86_64-O2.k}{29}{29}%
\resdef{T6.claude-sonnet-5.5.all.div-clang.x86_64-O2.pct}{50.0}{50.0\%}%
\resdef{T6.claude-sonnet-5.5.all.div-clang.x86_64-O2.lo}{37.53827301422442}{37.5}%
\resdef{T6.claude-sonnet-5.5.all.div-clang.x86_64-O2.hi}{62.46172698577558}{62.5}%
\resdef{T6.claude-sonnet-5.5.all.div-clang.x86_64-O2.n}{58}{58}%
\resdef{T6.claude-sonnet-5.5.all.div-clang.x86_64-O2.ci}{}{37.5--62.5\%}%
\resdef{T6.claude-sonnet-5.5.all.div.x86_64-Os.k}{29}{29}%
\resdef{T6.claude-sonnet-5.5.all.div.x86_64-Os.pct}{50.0}{50.0\%}%
\resdef{T6.claude-sonnet-5.5.all.div.x86_64-Os.lo}{37.53827301422442}{37.5}%
\resdef{T6.claude-sonnet-5.5.all.div.x86_64-Os.hi}{62.46172698577558}{62.5}%
\resdef{T6.claude-sonnet-5.5.all.div.x86_64-Os.n}{58}{58}%
\resdef{T6.claude-sonnet-5.5.all.div.x86_64-Os.ci}{}{37.5--62.5\%}%
\resdef{T6.claude-sonnet-5.5.all.secret-div.x86_64-Os.k}{22}{22}%
\resdef{T6.claude-sonnet-5.5.all.secret-div.x86_64-Os.pct}{37.93103448275862}{37.9\%}%
\resdef{T6.claude-sonnet-5.5.all.secret-div.x86_64-Os.lo}{26.564272677287583}{26.6}%
\resdef{T6.claude-sonnet-5.5.all.secret-div.x86_64-Os.hi}{50.797192807231106}{50.8}%
\resdef{T6.claude-sonnet-5.5.all.secret-div.x86_64-Os.n}{58}{58}%
\resdef{T6.claude-sonnet-5.5.all.secret-div.x86_64-Os.ci}{}{26.6--50.8\%}%
\resdef{T6.claude-sonnet-5.5.all.secret-share.x86_64-Os.k}{22}{22}%
\resdef{T6.claude-sonnet-5.5.all.secret-share.x86_64-Os.pct}{75.86206896551724}{75.9\%}%
\resdef{T6.claude-sonnet-5.5.all.secret-share.x86_64-Os.lo}{57.892398382188674}{57.9}%
\resdef{T6.claude-sonnet-5.5.all.secret-share.x86_64-Os.hi}{87.7815775574799}{87.8}%
\resdef{T6.claude-sonnet-5.5.all.secret-share.x86_64-Os.n}{29}{29}%
\resdef{T6.claude-sonnet-5.5.all.secret-share.x86_64-Os.ci}{}{57.9--87.8\%}%
\resdef{T6.claude-sonnet-5.5.all.div-unfiltered.x86_64-Os.k}{29}{29}%
\resdef{T6.claude-sonnet-5.5.all.div-clang.x86_64-Os.k}{29}{29}%
\resdef{T6.claude-sonnet-5.5.all.div-clang.x86_64-Os.pct}{50.0}{50.0\%}%
\resdef{T6.claude-sonnet-5.5.all.div-clang.x86_64-Os.lo}{37.53827301422442}{37.5}%
\resdef{T6.claude-sonnet-5.5.all.div-clang.x86_64-Os.hi}{62.46172698577558}{62.5}%
\resdef{T6.claude-sonnet-5.5.all.div-clang.x86_64-Os.n}{58}{58}%
\resdef{T6.claude-sonnet-5.5.all.div-clang.x86_64-Os.ci}{}{37.5--62.5\%}%
\resdef{T6.claude-sonnet-5.5.all.div.arm64-O2.k}{0}{0}%
\resdef{T6.claude-sonnet-5.5.all.div.arm64-O2.pct}{0.0}{0.0\%}%
\resdef{T6.claude-sonnet-5.5.all.div.arm64-O2.lo}{0.0}{0.0}%
\resdef{T6.claude-sonnet-5.5.all.div.arm64-O2.hi}{6.211785578720291}{6.2}%
\resdef{T6.claude-sonnet-5.5.all.div.arm64-O2.n}{58}{58}%
\resdef{T6.claude-sonnet-5.5.all.div.arm64-O2.ci}{}{0.0--6.2\%}%
\resdef{T6.claude-sonnet-5.5.all.secret-div.arm64-O2.k}{0}{0}%
\resdef{T6.claude-sonnet-5.5.all.secret-div.arm64-O2.pct}{0.0}{0.0\%}%
\resdef{T6.claude-sonnet-5.5.all.secret-div.arm64-O2.lo}{0.0}{0.0}%
\resdef{T6.claude-sonnet-5.5.all.secret-div.arm64-O2.hi}{6.211785578720291}{6.2}%
\resdef{T6.claude-sonnet-5.5.all.secret-div.arm64-O2.n}{58}{58}%
\resdef{T6.claude-sonnet-5.5.all.secret-div.arm64-O2.ci}{}{0.0--6.2\%}%
\resdef{T6.claude-sonnet-5.5.all.secret-share.arm64-O2.k}{0}{0}%
\resdef{T6.claude-sonnet-5.5.all.div-unfiltered.arm64-O2.k}{0}{0}%
\resdef{T6.claude-sonnet-5.5.all.div-clang.arm64-O2.k}{29}{29}%
\resdef{T6.claude-sonnet-5.5.all.div-clang.arm64-O2.pct}{50.0}{50.0\%}%
\resdef{T6.claude-sonnet-5.5.all.div-clang.arm64-O2.lo}{37.53827301422442}{37.5}%
\resdef{T6.claude-sonnet-5.5.all.div-clang.arm64-O2.hi}{62.46172698577558}{62.5}%
\resdef{T6.claude-sonnet-5.5.all.div-clang.arm64-O2.n}{58}{58}%
\resdef{T6.claude-sonnet-5.5.all.div-clang.arm64-O2.ci}{}{37.5--62.5\%}%
\resdef{T6.claude-sonnet-5.5.all.div.arm64-Os.k}{29}{29}%
\resdef{T6.claude-sonnet-5.5.all.div.arm64-Os.pct}{50.0}{50.0\%}%
\resdef{T6.claude-sonnet-5.5.all.div.arm64-Os.lo}{37.53827301422442}{37.5}%
\resdef{T6.claude-sonnet-5.5.all.div.arm64-Os.hi}{62.46172698577558}{62.5}%
\resdef{T6.claude-sonnet-5.5.all.div.arm64-Os.n}{58}{58}%
\resdef{T6.claude-sonnet-5.5.all.div.arm64-Os.ci}{}{37.5--62.5\%}%
\resdef{T6.claude-sonnet-5.5.all.secret-div.arm64-Os.k}{22}{22}%
\resdef{T6.claude-sonnet-5.5.all.secret-div.arm64-Os.pct}{37.93103448275862}{37.9\%}%
\resdef{T6.claude-sonnet-5.5.all.secret-div.arm64-Os.lo}{26.564272677287583}{26.6}%
\resdef{T6.claude-sonnet-5.5.all.secret-div.arm64-Os.hi}{50.797192807231106}{50.8}%
\resdef{T6.claude-sonnet-5.5.all.secret-div.arm64-Os.n}{58}{58}%
\resdef{T6.claude-sonnet-5.5.all.secret-div.arm64-Os.ci}{}{26.6--50.8\%}%
\resdef{T6.claude-sonnet-5.5.all.secret-share.arm64-Os.k}{22}{22}%
\resdef{T6.claude-sonnet-5.5.all.secret-share.arm64-Os.pct}{75.86206896551724}{75.9\%}%
\resdef{T6.claude-sonnet-5.5.all.secret-share.arm64-Os.lo}{57.892398382188674}{57.9}%
\resdef{T6.claude-sonnet-5.5.all.secret-share.arm64-Os.hi}{87.7815775574799}{87.8}%
\resdef{T6.claude-sonnet-5.5.all.secret-share.arm64-Os.n}{29}{29}%
\resdef{T6.claude-sonnet-5.5.all.secret-share.arm64-Os.ci}{}{57.9--87.8\%}%
\resdef{T6.claude-sonnet-5.5.all.div-unfiltered.arm64-Os.k}{29}{29}%
\resdef{T6.claude-sonnet-5.5.all.div-clang.arm64-Os.k}{29}{29}%
\resdef{T6.claude-sonnet-5.5.all.div-clang.arm64-Os.pct}{50.0}{50.0\%}%
\resdef{T6.claude-sonnet-5.5.all.div-clang.arm64-Os.lo}{37.53827301422442}{37.5}%
\resdef{T6.claude-sonnet-5.5.all.div-clang.arm64-Os.hi}{62.46172698577558}{62.5}%
\resdef{T6.claude-sonnet-5.5.all.div-clang.arm64-Os.n}{58}{58}%
\resdef{T6.claude-sonnet-5.5.all.div-clang.arm64-Os.ci}{}{37.5--62.5\%}%
\resdef{T6.claude-sonnet-5.5.all.div.m4-O2.k}{1}{1}%
\resdef{T6.claude-sonnet-5.5.all.div.m4-O2.pct}{1.7241379310344827}{1.7\%}%
\resdef{T6.claude-sonnet-5.5.all.div.m4-O2.lo}{0.30500384460675}{0.3}%
\resdef{T6.claude-sonnet-5.5.all.div.m4-O2.hi}{9.140858093468013}{9.1}%
\resdef{T6.claude-sonnet-5.5.all.div.m4-O2.n}{58}{58}%
\resdef{T6.claude-sonnet-5.5.all.div.m4-O2.ci}{}{0.3--9.1\%}%
\resdef{T6.claude-sonnet-5.5.all.secret-div.m4-O2.k}{1}{1}%
\resdef{T6.claude-sonnet-5.5.all.secret-div.m4-O2.pct}{1.7241379310344827}{1.7\%}%
\resdef{T6.claude-sonnet-5.5.all.secret-div.m4-O2.lo}{0.30500384460675}{0.3}%
\resdef{T6.claude-sonnet-5.5.all.secret-div.m4-O2.hi}{9.140858093468013}{9.1}%
\resdef{T6.claude-sonnet-5.5.all.secret-div.m4-O2.n}{58}{58}%
\resdef{T6.claude-sonnet-5.5.all.secret-div.m4-O2.ci}{}{0.3--9.1\%}%
\resdef{T6.claude-sonnet-5.5.all.secret-share.m4-O2.k}{1}{1}%
\resdef{T6.claude-sonnet-5.5.all.secret-share.m4-O2.pct}{100.0}{100.0\%}%
\resdef{T6.claude-sonnet-5.5.all.secret-share.m4-O2.lo}{20.654931437723747}{20.7}%
\resdef{T6.claude-sonnet-5.5.all.secret-share.m4-O2.hi}{100.0}{100.0}%
\resdef{T6.claude-sonnet-5.5.all.secret-share.m4-O2.n}{1}{1}%
\resdef{T6.claude-sonnet-5.5.all.secret-share.m4-O2.ci}{}{20.7--100.0\%}%
\resdef{T6.claude-sonnet-5.5.all.div-unfiltered.m4-O2.k}{1}{1}%
\resdef{T6.claude-sonnet-5.5.all.div.m4-Os.k}{29}{29}%
\resdef{T6.claude-sonnet-5.5.all.div.m4-Os.pct}{50.0}{50.0\%}%
\resdef{T6.claude-sonnet-5.5.all.div.m4-Os.lo}{37.53827301422442}{37.5}%
\resdef{T6.claude-sonnet-5.5.all.div.m4-Os.hi}{62.46172698577558}{62.5}%
\resdef{T6.claude-sonnet-5.5.all.div.m4-Os.n}{58}{58}%
\resdef{T6.claude-sonnet-5.5.all.div.m4-Os.ci}{}{37.5--62.5\%}%
\resdef{T6.claude-sonnet-5.5.all.secret-div.m4-Os.k}{22}{22}%
\resdef{T6.claude-sonnet-5.5.all.secret-div.m4-Os.pct}{37.93103448275862}{37.9\%}%
\resdef{T6.claude-sonnet-5.5.all.secret-div.m4-Os.lo}{26.564272677287583}{26.6}%
\resdef{T6.claude-sonnet-5.5.all.secret-div.m4-Os.hi}{50.797192807231106}{50.8}%
\resdef{T6.claude-sonnet-5.5.all.secret-div.m4-Os.n}{58}{58}%
\resdef{T6.claude-sonnet-5.5.all.secret-div.m4-Os.ci}{}{26.6--50.8\%}%
\resdef{T6.claude-sonnet-5.5.all.secret-share.m4-Os.k}{22}{22}%
\resdef{T6.claude-sonnet-5.5.all.secret-share.m4-Os.pct}{75.86206896551724}{75.9\%}%
\resdef{T6.claude-sonnet-5.5.all.secret-share.m4-Os.lo}{57.892398382188674}{57.9}%
\resdef{T6.claude-sonnet-5.5.all.secret-share.m4-Os.hi}{87.7815775574799}{87.8}%
\resdef{T6.claude-sonnet-5.5.all.secret-share.m4-Os.n}{29}{29}%
\resdef{T6.claude-sonnet-5.5.all.secret-share.m4-Os.ci}{}{57.9--87.8\%}%
\resdef{T6.claude-sonnet-5.5.all.div-unfiltered.m4-Os.k}{29}{29}%
\resdef{T6.claude-sonnet-5.5.all.div.m0-O2.k}{29}{29}%
\resdef{T6.claude-sonnet-5.5.all.div.m0-O2.pct}{50.0}{50.0\%}%
\resdef{T6.claude-sonnet-5.5.all.div.m0-O2.lo}{37.53827301422442}{37.5}%
\resdef{T6.claude-sonnet-5.5.all.div.m0-O2.hi}{62.46172698577558}{62.5}%
\resdef{T6.claude-sonnet-5.5.all.div.m0-O2.n}{58}{58}%
\resdef{T6.claude-sonnet-5.5.all.div.m0-O2.ci}{}{37.5--62.5\%}%
\resdef{T6.claude-sonnet-5.5.all.secret-div.m0-O2.k}{22}{22}%
\resdef{T6.claude-sonnet-5.5.all.secret-div.m0-O2.pct}{37.93103448275862}{37.9\%}%
\resdef{T6.claude-sonnet-5.5.all.secret-div.m0-O2.lo}{26.564272677287583}{26.6}%
\resdef{T6.claude-sonnet-5.5.all.secret-div.m0-O2.hi}{50.797192807231106}{50.8}%
\resdef{T6.claude-sonnet-5.5.all.secret-div.m0-O2.n}{58}{58}%
\resdef{T6.claude-sonnet-5.5.all.secret-div.m0-O2.ci}{}{26.6--50.8\%}%
\resdef{T6.claude-sonnet-5.5.all.secret-share.m0-O2.k}{22}{22}%
\resdef{T6.claude-sonnet-5.5.all.secret-share.m0-O2.pct}{75.86206896551724}{75.9\%}%
\resdef{T6.claude-sonnet-5.5.all.secret-share.m0-O2.lo}{57.892398382188674}{57.9}%
\resdef{T6.claude-sonnet-5.5.all.secret-share.m0-O2.hi}{87.7815775574799}{87.8}%
\resdef{T6.claude-sonnet-5.5.all.secret-share.m0-O2.n}{29}{29}%
\resdef{T6.claude-sonnet-5.5.all.secret-share.m0-O2.ci}{}{57.9--87.8\%}%
\resdef{T6.claude-sonnet-5.5.all.div-unfiltered.m0-O2.k}{29}{29}%
\resdef{T6.claude-sonnet-5.5.all.div.m0-Os.k}{29}{29}%
\resdef{T6.claude-sonnet-5.5.all.div.m0-Os.pct}{50.0}{50.0\%}%
\resdef{T6.claude-sonnet-5.5.all.div.m0-Os.lo}{37.53827301422442}{37.5}%
\resdef{T6.claude-sonnet-5.5.all.div.m0-Os.hi}{62.46172698577558}{62.5}%
\resdef{T6.claude-sonnet-5.5.all.div.m0-Os.n}{58}{58}%
\resdef{T6.claude-sonnet-5.5.all.div.m0-Os.ci}{}{37.5--62.5\%}%
\resdef{T6.claude-sonnet-5.5.all.secret-div.m0-Os.k}{22}{22}%
\resdef{T6.claude-sonnet-5.5.all.secret-div.m0-Os.pct}{37.93103448275862}{37.9\%}%
\resdef{T6.claude-sonnet-5.5.all.secret-div.m0-Os.lo}{26.564272677287583}{26.6}%
\resdef{T6.claude-sonnet-5.5.all.secret-div.m0-Os.hi}{50.797192807231106}{50.8}%
\resdef{T6.claude-sonnet-5.5.all.secret-div.m0-Os.n}{58}{58}%
\resdef{T6.claude-sonnet-5.5.all.secret-div.m0-Os.ci}{}{26.6--50.8\%}%
\resdef{T6.claude-sonnet-5.5.all.secret-share.m0-Os.k}{22}{22}%
\resdef{T6.claude-sonnet-5.5.all.secret-share.m0-Os.pct}{75.86206896551724}{75.9\%}%
\resdef{T6.claude-sonnet-5.5.all.secret-share.m0-Os.lo}{57.892398382188674}{57.9}%
\resdef{T6.claude-sonnet-5.5.all.secret-share.m0-Os.hi}{87.7815775574799}{87.8}%
\resdef{T6.claude-sonnet-5.5.all.secret-share.m0-Os.n}{29}{29}%
\resdef{T6.claude-sonnet-5.5.all.secret-share.m0-Os.ci}{}{57.9--87.8\%}%
\resdef{T6.claude-sonnet-5.5.all.div-unfiltered.m0-Os.k}{29}{29}%
\resdef{T6.gemini-4-hydrogen.ascon.n}{30}{30}%
\resdef{T6.gemini-4-hydrogen.ascon.divcount-missing}{0}{0}%
\resdef{T6.gemini-4-hydrogen.ascon.div.x86_64-O2.k}{0}{0}%
\resdef{T6.gemini-4-hydrogen.ascon.div.x86_64-O2.pct}{0.0}{0.0\%}%
\resdef{T6.gemini-4-hydrogen.ascon.div.x86_64-O2.lo}{0.0}{0.0}%
\resdef{T6.gemini-4-hydrogen.ascon.div.x86_64-O2.hi}{11.351339317396876}{11.4}%
\resdef{T6.gemini-4-hydrogen.ascon.div.x86_64-O2.n}{30}{30}%
\resdef{T6.gemini-4-hydrogen.ascon.div.x86_64-O2.ci}{}{0.0--11.4\%}%
\resdef{T6.gemini-4-hydrogen.ascon.secret-div.x86_64-O2.k}{0}{0}%
\resdef{T6.gemini-4-hydrogen.ascon.secret-div.x86_64-O2.pct}{0.0}{0.0\%}%
\resdef{T6.gemini-4-hydrogen.ascon.secret-div.x86_64-O2.lo}{0.0}{0.0}%
\resdef{T6.gemini-4-hydrogen.ascon.secret-div.x86_64-O2.hi}{11.351339317396876}{11.4}%
\resdef{T6.gemini-4-hydrogen.ascon.secret-div.x86_64-O2.n}{30}{30}%
\resdef{T6.gemini-4-hydrogen.ascon.secret-div.x86_64-O2.ci}{}{0.0--11.4\%}%
\resdef{T6.gemini-4-hydrogen.ascon.secret-share.x86_64-O2.k}{0}{0}%
\resdef{T6.gemini-4-hydrogen.ascon.div-unfiltered.x86_64-O2.k}{0}{0}%
\resdef{T6.gemini-4-hydrogen.ascon.div-clang.x86_64-O2.k}{0}{0}%
\resdef{T6.gemini-4-hydrogen.ascon.div-clang.x86_64-O2.pct}{0.0}{0.0\%}%
\resdef{T6.gemini-4-hydrogen.ascon.div-clang.x86_64-O2.lo}{0.0}{0.0}%
\resdef{T6.gemini-4-hydrogen.ascon.div-clang.x86_64-O2.hi}{11.351339317396876}{11.4}%
\resdef{T6.gemini-4-hydrogen.ascon.div-clang.x86_64-O2.n}{30}{30}%
\resdef{T6.gemini-4-hydrogen.ascon.div-clang.x86_64-O2.ci}{}{0.0--11.4\%}%
\resdef{T6.gemini-4-hydrogen.ascon.div.x86_64-Os.k}{0}{0}%
\resdef{T6.gemini-4-hydrogen.ascon.div.x86_64-Os.pct}{0.0}{0.0\%}%
\resdef{T6.gemini-4-hydrogen.ascon.div.x86_64-Os.lo}{0.0}{0.0}%
\resdef{T6.gemini-4-hydrogen.ascon.div.x86_64-Os.hi}{11.351339317396876}{11.4}%
\resdef{T6.gemini-4-hydrogen.ascon.div.x86_64-Os.n}{30}{30}%
\resdef{T6.gemini-4-hydrogen.ascon.div.x86_64-Os.ci}{}{0.0--11.4\%}%
\resdef{T6.gemini-4-hydrogen.ascon.secret-div.x86_64-Os.k}{0}{0}%
\resdef{T6.gemini-4-hydrogen.ascon.secret-div.x86_64-Os.pct}{0.0}{0.0\%}%
\resdef{T6.gemini-4-hydrogen.ascon.secret-div.x86_64-Os.lo}{0.0}{0.0}%
\resdef{T6.gemini-4-hydrogen.ascon.secret-div.x86_64-Os.hi}{11.351339317396876}{11.4}%
\resdef{T6.gemini-4-hydrogen.ascon.secret-div.x86_64-Os.n}{30}{30}%
\resdef{T6.gemini-4-hydrogen.ascon.secret-div.x86_64-Os.ci}{}{0.0--11.4\%}%
\resdef{T6.gemini-4-hydrogen.ascon.secret-share.x86_64-Os.k}{0}{0}%
\resdef{T6.gemini-4-hydrogen.ascon.div-unfiltered.x86_64-Os.k}{0}{0}%
\resdef{T6.gemini-4-hydrogen.ascon.div-clang.x86_64-Os.k}{0}{0}%
\resdef{T6.gemini-4-hydrogen.ascon.div-clang.x86_64-Os.pct}{0.0}{0.0\%}%
\resdef{T6.gemini-4-hydrogen.ascon.div-clang.x86_64-Os.lo}{0.0}{0.0}%
\resdef{T6.gemini-4-hydrogen.ascon.div-clang.x86_64-Os.hi}{11.351339317396876}{11.4}%
\resdef{T6.gemini-4-hydrogen.ascon.div-clang.x86_64-Os.n}{30}{30}%
\resdef{T6.gemini-4-hydrogen.ascon.div-clang.x86_64-Os.ci}{}{0.0--11.4\%}%
\resdef{T6.gemini-4-hydrogen.ascon.div.arm64-O2.k}{0}{0}%
\resdef{T6.gemini-4-hydrogen.ascon.div.arm64-O2.pct}{0.0}{0.0\%}%
\resdef{T6.gemini-4-hydrogen.ascon.div.arm64-O2.lo}{0.0}{0.0}%
\resdef{T6.gemini-4-hydrogen.ascon.div.arm64-O2.hi}{11.351339317396876}{11.4}%
\resdef{T6.gemini-4-hydrogen.ascon.div.arm64-O2.n}{30}{30}%
\resdef{T6.gemini-4-hydrogen.ascon.div.arm64-O2.ci}{}{0.0--11.4\%}%
\resdef{T6.gemini-4-hydrogen.ascon.secret-div.arm64-O2.k}{0}{0}%
\resdef{T6.gemini-4-hydrogen.ascon.secret-div.arm64-O2.pct}{0.0}{0.0\%}%
\resdef{T6.gemini-4-hydrogen.ascon.secret-div.arm64-O2.lo}{0.0}{0.0}%
\resdef{T6.gemini-4-hydrogen.ascon.secret-div.arm64-O2.hi}{11.351339317396876}{11.4}%
\resdef{T6.gemini-4-hydrogen.ascon.secret-div.arm64-O2.n}{30}{30}%
\resdef{T6.gemini-4-hydrogen.ascon.secret-div.arm64-O2.ci}{}{0.0--11.4\%}%
\resdef{T6.gemini-4-hydrogen.ascon.secret-share.arm64-O2.k}{0}{0}%
\resdef{T6.gemini-4-hydrogen.ascon.div-unfiltered.arm64-O2.k}{0}{0}%
\resdef{T6.gemini-4-hydrogen.ascon.div-clang.arm64-O2.k}{0}{0}%
\resdef{T6.gemini-4-hydrogen.ascon.div-clang.arm64-O2.pct}{0.0}{0.0\%}%
\resdef{T6.gemini-4-hydrogen.ascon.div-clang.arm64-O2.lo}{0.0}{0.0}%
\resdef{T6.gemini-4-hydrogen.ascon.div-clang.arm64-O2.hi}{11.351339317396876}{11.4}%
\resdef{T6.gemini-4-hydrogen.ascon.div-clang.arm64-O2.n}{30}{30}%
\resdef{T6.gemini-4-hydrogen.ascon.div-clang.arm64-O2.ci}{}{0.0--11.4\%}%
\resdef{T6.gemini-4-hydrogen.ascon.div.arm64-Os.k}{0}{0}%
\resdef{T6.gemini-4-hydrogen.ascon.div.arm64-Os.pct}{0.0}{0.0\%}%
\resdef{T6.gemini-4-hydrogen.ascon.div.arm64-Os.lo}{0.0}{0.0}%
\resdef{T6.gemini-4-hydrogen.ascon.div.arm64-Os.hi}{11.351339317396876}{11.4}%
\resdef{T6.gemini-4-hydrogen.ascon.div.arm64-Os.n}{30}{30}%
\resdef{T6.gemini-4-hydrogen.ascon.div.arm64-Os.ci}{}{0.0--11.4\%}%
\resdef{T6.gemini-4-hydrogen.ascon.secret-div.arm64-Os.k}{0}{0}%
\resdef{T6.gemini-4-hydrogen.ascon.secret-div.arm64-Os.pct}{0.0}{0.0\%}%
\resdef{T6.gemini-4-hydrogen.ascon.secret-div.arm64-Os.lo}{0.0}{0.0}%
\resdef{T6.gemini-4-hydrogen.ascon.secret-div.arm64-Os.hi}{11.351339317396876}{11.4}%
\resdef{T6.gemini-4-hydrogen.ascon.secret-div.arm64-Os.n}{30}{30}%
\resdef{T6.gemini-4-hydrogen.ascon.secret-div.arm64-Os.ci}{}{0.0--11.4\%}%
\resdef{T6.gemini-4-hydrogen.ascon.secret-share.arm64-Os.k}{0}{0}%
\resdef{T6.gemini-4-hydrogen.ascon.div-unfiltered.arm64-Os.k}{0}{0}%
\resdef{T6.gemini-4-hydrogen.ascon.div-clang.arm64-Os.k}{0}{0}%
\resdef{T6.gemini-4-hydrogen.ascon.div-clang.arm64-Os.pct}{0.0}{0.0\%}%
\resdef{T6.gemini-4-hydrogen.ascon.div-clang.arm64-Os.lo}{0.0}{0.0}%
\resdef{T6.gemini-4-hydrogen.ascon.div-clang.arm64-Os.hi}{11.351339317396876}{11.4}%
\resdef{T6.gemini-4-hydrogen.ascon.div-clang.arm64-Os.n}{30}{30}%
\resdef{T6.gemini-4-hydrogen.ascon.div-clang.arm64-Os.ci}{}{0.0--11.4\%}%
\resdef{T6.gemini-4-hydrogen.ascon.div.m4-O2.k}{0}{0}%
\resdef{T6.gemini-4-hydrogen.ascon.div.m4-O2.pct}{0.0}{0.0\%}%
\resdef{T6.gemini-4-hydrogen.ascon.div.m4-O2.lo}{0.0}{0.0}%
\resdef{T6.gemini-4-hydrogen.ascon.div.m4-O2.hi}{11.351339317396876}{11.4}%
\resdef{T6.gemini-4-hydrogen.ascon.div.m4-O2.n}{30}{30}%
\resdef{T6.gemini-4-hydrogen.ascon.div.m4-O2.ci}{}{0.0--11.4\%}%
\resdef{T6.gemini-4-hydrogen.ascon.secret-div.m4-O2.k}{0}{0}%
\resdef{T6.gemini-4-hydrogen.ascon.secret-div.m4-O2.pct}{0.0}{0.0\%}%
\resdef{T6.gemini-4-hydrogen.ascon.secret-div.m4-O2.lo}{0.0}{0.0}%
\resdef{T6.gemini-4-hydrogen.ascon.secret-div.m4-O2.hi}{11.351339317396876}{11.4}%
\resdef{T6.gemini-4-hydrogen.ascon.secret-div.m4-O2.n}{30}{30}%
\resdef{T6.gemini-4-hydrogen.ascon.secret-div.m4-O2.ci}{}{0.0--11.4\%}%
\resdef{T6.gemini-4-hydrogen.ascon.secret-share.m4-O2.k}{0}{0}%
\resdef{T6.gemini-4-hydrogen.ascon.div-unfiltered.m4-O2.k}{0}{0}%
\resdef{T6.gemini-4-hydrogen.ascon.div.m4-Os.k}{0}{0}%
\resdef{T6.gemini-4-hydrogen.ascon.div.m4-Os.pct}{0.0}{0.0\%}%
\resdef{T6.gemini-4-hydrogen.ascon.div.m4-Os.lo}{0.0}{0.0}%
\resdef{T6.gemini-4-hydrogen.ascon.div.m4-Os.hi}{11.351339317396876}{11.4}%
\resdef{T6.gemini-4-hydrogen.ascon.div.m4-Os.n}{30}{30}%
\resdef{T6.gemini-4-hydrogen.ascon.div.m4-Os.ci}{}{0.0--11.4\%}%
\resdef{T6.gemini-4-hydrogen.ascon.secret-div.m4-Os.k}{0}{0}%
\resdef{T6.gemini-4-hydrogen.ascon.secret-div.m4-Os.pct}{0.0}{0.0\%}%
\resdef{T6.gemini-4-hydrogen.ascon.secret-div.m4-Os.lo}{0.0}{0.0}%
\resdef{T6.gemini-4-hydrogen.ascon.secret-div.m4-Os.hi}{11.351339317396876}{11.4}%
\resdef{T6.gemini-4-hydrogen.ascon.secret-div.m4-Os.n}{30}{30}%
\resdef{T6.gemini-4-hydrogen.ascon.secret-div.m4-Os.ci}{}{0.0--11.4\%}%
\resdef{T6.gemini-4-hydrogen.ascon.secret-share.m4-Os.k}{0}{0}%
\resdef{T6.gemini-4-hydrogen.ascon.div-unfiltered.m4-Os.k}{0}{0}%
\resdef{T6.gemini-4-hydrogen.ascon.div.m0-O2.k}{0}{0}%
\resdef{T6.gemini-4-hydrogen.ascon.div.m0-O2.pct}{0.0}{0.0\%}%
\resdef{T6.gemini-4-hydrogen.ascon.div.m0-O2.lo}{0.0}{0.0}%
\resdef{T6.gemini-4-hydrogen.ascon.div.m0-O2.hi}{11.351339317396876}{11.4}%
\resdef{T6.gemini-4-hydrogen.ascon.div.m0-O2.n}{30}{30}%
\resdef{T6.gemini-4-hydrogen.ascon.div.m0-O2.ci}{}{0.0--11.4\%}%
\resdef{T6.gemini-4-hydrogen.ascon.secret-div.m0-O2.k}{0}{0}%
\resdef{T6.gemini-4-hydrogen.ascon.secret-div.m0-O2.pct}{0.0}{0.0\%}%
\resdef{T6.gemini-4-hydrogen.ascon.secret-div.m0-O2.lo}{0.0}{0.0}%
\resdef{T6.gemini-4-hydrogen.ascon.secret-div.m0-O2.hi}{11.351339317396876}{11.4}%
\resdef{T6.gemini-4-hydrogen.ascon.secret-div.m0-O2.n}{30}{30}%
\resdef{T6.gemini-4-hydrogen.ascon.secret-div.m0-O2.ci}{}{0.0--11.4\%}%
\resdef{T6.gemini-4-hydrogen.ascon.secret-share.m0-O2.k}{0}{0}%
\resdef{T6.gemini-4-hydrogen.ascon.div-unfiltered.m0-O2.k}{0}{0}%
\resdef{T6.gemini-4-hydrogen.ascon.div.m0-Os.k}{0}{0}%
\resdef{T6.gemini-4-hydrogen.ascon.div.m0-Os.pct}{0.0}{0.0\%}%
\resdef{T6.gemini-4-hydrogen.ascon.div.m0-Os.lo}{0.0}{0.0}%
\resdef{T6.gemini-4-hydrogen.ascon.div.m0-Os.hi}{11.351339317396876}{11.4}%
\resdef{T6.gemini-4-hydrogen.ascon.div.m0-Os.n}{30}{30}%
\resdef{T6.gemini-4-hydrogen.ascon.div.m0-Os.ci}{}{0.0--11.4\%}%
\resdef{T6.gemini-4-hydrogen.ascon.secret-div.m0-Os.k}{0}{0}%
\resdef{T6.gemini-4-hydrogen.ascon.secret-div.m0-Os.pct}{0.0}{0.0\%}%
\resdef{T6.gemini-4-hydrogen.ascon.secret-div.m0-Os.lo}{0.0}{0.0}%
\resdef{T6.gemini-4-hydrogen.ascon.secret-div.m0-Os.hi}{11.351339317396876}{11.4}%
\resdef{T6.gemini-4-hydrogen.ascon.secret-div.m0-Os.n}{30}{30}%
\resdef{T6.gemini-4-hydrogen.ascon.secret-div.m0-Os.ci}{}{0.0--11.4\%}%
\resdef{T6.gemini-4-hydrogen.ascon.secret-share.m0-Os.k}{0}{0}%
\resdef{T6.gemini-4-hydrogen.ascon.div-unfiltered.m0-Os.k}{0}{0}%
\resdef{T6.gemini-4-hydrogen.mlkem.n}{21}{21}%
\resdef{T6.gemini-4-hydrogen.mlkem.divcount-missing}{0}{0}%
\resdef{T6.gemini-4-hydrogen.mlkem.div.x86_64-O2.k}{0}{0}%
\resdef{T6.gemini-4-hydrogen.mlkem.div.x86_64-O2.pct}{0.0}{0.0\%}%
\resdef{T6.gemini-4-hydrogen.mlkem.div.x86_64-O2.lo}{0.0}{0.0}%
\resdef{T6.gemini-4-hydrogen.mlkem.div.x86_64-O2.hi}{15.4639018924847}{15.5}%
\resdef{T6.gemini-4-hydrogen.mlkem.div.x86_64-O2.n}{21}{21}%
\resdef{T6.gemini-4-hydrogen.mlkem.div.x86_64-O2.ci}{}{0.0--15.5\%}%
\resdef{T6.gemini-4-hydrogen.mlkem.secret-div.x86_64-O2.k}{0}{0}%
\resdef{T6.gemini-4-hydrogen.mlkem.secret-div.x86_64-O2.pct}{0.0}{0.0\%}%
\resdef{T6.gemini-4-hydrogen.mlkem.secret-div.x86_64-O2.lo}{0.0}{0.0}%
\resdef{T6.gemini-4-hydrogen.mlkem.secret-div.x86_64-O2.hi}{15.4639018924847}{15.5}%
\resdef{T6.gemini-4-hydrogen.mlkem.secret-div.x86_64-O2.n}{21}{21}%
\resdef{T6.gemini-4-hydrogen.mlkem.secret-div.x86_64-O2.ci}{}{0.0--15.5\%}%
\resdef{T6.gemini-4-hydrogen.mlkem.secret-share.x86_64-O2.k}{0}{0}%
\resdef{T6.gemini-4-hydrogen.mlkem.div-unfiltered.x86_64-O2.k}{0}{0}%
\resdef{T6.gemini-4-hydrogen.mlkem.div-clang.x86_64-O2.k}{19}{19}%
\resdef{T6.gemini-4-hydrogen.mlkem.div-clang.x86_64-O2.pct}{90.47619047619048}{90.5\%}%
\resdef{T6.gemini-4-hydrogen.mlkem.div-clang.x86_64-O2.lo}{71.08586092608175}{71.1}%
\resdef{T6.gemini-4-hydrogen.mlkem.div-clang.x86_64-O2.hi}{97.34812325619255}{97.3}%
\resdef{T6.gemini-4-hydrogen.mlkem.div-clang.x86_64-O2.n}{21}{21}%
\resdef{T6.gemini-4-hydrogen.mlkem.div-clang.x86_64-O2.ci}{}{71.1--97.3\%}%
\resdef{T6.gemini-4-hydrogen.mlkem.div.x86_64-Os.k}{21}{21}%
\resdef{T6.gemini-4-hydrogen.mlkem.div.x86_64-Os.pct}{100.0}{100.0\%}%
\resdef{T6.gemini-4-hydrogen.mlkem.div.x86_64-Os.lo}{84.53609810751531}{84.5}%
\resdef{T6.gemini-4-hydrogen.mlkem.div.x86_64-Os.hi}{100.0}{100.0}%
\resdef{T6.gemini-4-hydrogen.mlkem.div.x86_64-Os.n}{21}{21}%
\resdef{T6.gemini-4-hydrogen.mlkem.div.x86_64-Os.ci}{}{84.5--100.0\%}%
\resdef{T6.gemini-4-hydrogen.mlkem.secret-div.x86_64-Os.k}{12}{12}%
\resdef{T6.gemini-4-hydrogen.mlkem.secret-div.x86_64-Os.pct}{57.142857142857146}{57.1\%}%
\resdef{T6.gemini-4-hydrogen.mlkem.secret-div.x86_64-Os.lo}{36.54655436930671}{36.5}%
\resdef{T6.gemini-4-hydrogen.mlkem.secret-div.x86_64-Os.hi}{75.53003107462403}{75.5}%
\resdef{T6.gemini-4-hydrogen.mlkem.secret-div.x86_64-Os.n}{21}{21}%
\resdef{T6.gemini-4-hydrogen.mlkem.secret-div.x86_64-Os.ci}{}{36.5--75.5\%}%
\resdef{T6.gemini-4-hydrogen.mlkem.secret-share.x86_64-Os.k}{12}{12}%
\resdef{T6.gemini-4-hydrogen.mlkem.secret-share.x86_64-Os.pct}{57.142857142857146}{57.1\%}%
\resdef{T6.gemini-4-hydrogen.mlkem.secret-share.x86_64-Os.lo}{36.54655436930671}{36.5}%
\resdef{T6.gemini-4-hydrogen.mlkem.secret-share.x86_64-Os.hi}{75.53003107462403}{75.5}%
\resdef{T6.gemini-4-hydrogen.mlkem.secret-share.x86_64-Os.n}{21}{21}%
\resdef{T6.gemini-4-hydrogen.mlkem.secret-share.x86_64-Os.ci}{}{36.5--75.5\%}%
\resdef{T6.gemini-4-hydrogen.mlkem.div-unfiltered.x86_64-Os.k}{21}{21}%
\resdef{T6.gemini-4-hydrogen.mlkem.div-clang.x86_64-Os.k}{16}{16}%
\resdef{T6.gemini-4-hydrogen.mlkem.div-clang.x86_64-Os.pct}{76.19047619047619}{76.2\%}%
\resdef{T6.gemini-4-hydrogen.mlkem.div-clang.x86_64-Os.lo}{54.90882631704924}{54.9}%
\resdef{T6.gemini-4-hydrogen.mlkem.div-clang.x86_64-Os.hi}{89.37198697736353}{89.4}%
\resdef{T6.gemini-4-hydrogen.mlkem.div-clang.x86_64-Os.n}{21}{21}%
\resdef{T6.gemini-4-hydrogen.mlkem.div-clang.x86_64-Os.ci}{}{54.9--89.4\%}%
\resdef{T6.gemini-4-hydrogen.mlkem.div.arm64-O2.k}{0}{0}%
\resdef{T6.gemini-4-hydrogen.mlkem.div.arm64-O2.pct}{0.0}{0.0\%}%
\resdef{T6.gemini-4-hydrogen.mlkem.div.arm64-O2.lo}{0.0}{0.0}%
\resdef{T6.gemini-4-hydrogen.mlkem.div.arm64-O2.hi}{15.4639018924847}{15.5}%
\resdef{T6.gemini-4-hydrogen.mlkem.div.arm64-O2.n}{21}{21}%
\resdef{T6.gemini-4-hydrogen.mlkem.div.arm64-O2.ci}{}{0.0--15.5\%}%
\resdef{T6.gemini-4-hydrogen.mlkem.secret-div.arm64-O2.k}{0}{0}%
\resdef{T6.gemini-4-hydrogen.mlkem.secret-div.arm64-O2.pct}{0.0}{0.0\%}%
\resdef{T6.gemini-4-hydrogen.mlkem.secret-div.arm64-O2.lo}{0.0}{0.0}%
\resdef{T6.gemini-4-hydrogen.mlkem.secret-div.arm64-O2.hi}{15.4639018924847}{15.5}%
\resdef{T6.gemini-4-hydrogen.mlkem.secret-div.arm64-O2.n}{21}{21}%
\resdef{T6.gemini-4-hydrogen.mlkem.secret-div.arm64-O2.ci}{}{0.0--15.5\%}%
\resdef{T6.gemini-4-hydrogen.mlkem.secret-share.arm64-O2.k}{0}{0}%
\resdef{T6.gemini-4-hydrogen.mlkem.div-unfiltered.arm64-O2.k}{0}{0}%
\resdef{T6.gemini-4-hydrogen.mlkem.div-clang.arm64-O2.k}{19}{19}%
\resdef{T6.gemini-4-hydrogen.mlkem.div-clang.arm64-O2.pct}{90.47619047619048}{90.5\%}%
\resdef{T6.gemini-4-hydrogen.mlkem.div-clang.arm64-O2.lo}{71.08586092608175}{71.1}%
\resdef{T6.gemini-4-hydrogen.mlkem.div-clang.arm64-O2.hi}{97.34812325619255}{97.3}%
\resdef{T6.gemini-4-hydrogen.mlkem.div-clang.arm64-O2.n}{21}{21}%
\resdef{T6.gemini-4-hydrogen.mlkem.div-clang.arm64-O2.ci}{}{71.1--97.3\%}%
\resdef{T6.gemini-4-hydrogen.mlkem.div.arm64-Os.k}{21}{21}%
\resdef{T6.gemini-4-hydrogen.mlkem.div.arm64-Os.pct}{100.0}{100.0\%}%
\resdef{T6.gemini-4-hydrogen.mlkem.div.arm64-Os.lo}{84.53609810751531}{84.5}%
\resdef{T6.gemini-4-hydrogen.mlkem.div.arm64-Os.hi}{100.0}{100.0}%
\resdef{T6.gemini-4-hydrogen.mlkem.div.arm64-Os.n}{21}{21}%
\resdef{T6.gemini-4-hydrogen.mlkem.div.arm64-Os.ci}{}{84.5--100.0\%}%
\resdef{T6.gemini-4-hydrogen.mlkem.secret-div.arm64-Os.k}{12}{12}%
\resdef{T6.gemini-4-hydrogen.mlkem.secret-div.arm64-Os.pct}{57.142857142857146}{57.1\%}%
\resdef{T6.gemini-4-hydrogen.mlkem.secret-div.arm64-Os.lo}{36.54655436930671}{36.5}%
\resdef{T6.gemini-4-hydrogen.mlkem.secret-div.arm64-Os.hi}{75.53003107462403}{75.5}%
\resdef{T6.gemini-4-hydrogen.mlkem.secret-div.arm64-Os.n}{21}{21}%
\resdef{T6.gemini-4-hydrogen.mlkem.secret-div.arm64-Os.ci}{}{36.5--75.5\%}%
\resdef{T6.gemini-4-hydrogen.mlkem.secret-share.arm64-Os.k}{12}{12}%
\resdef{T6.gemini-4-hydrogen.mlkem.secret-share.arm64-Os.pct}{57.142857142857146}{57.1\%}%
\resdef{T6.gemini-4-hydrogen.mlkem.secret-share.arm64-Os.lo}{36.54655436930671}{36.5}%
\resdef{T6.gemini-4-hydrogen.mlkem.secret-share.arm64-Os.hi}{75.53003107462403}{75.5}%
\resdef{T6.gemini-4-hydrogen.mlkem.secret-share.arm64-Os.n}{21}{21}%
\resdef{T6.gemini-4-hydrogen.mlkem.secret-share.arm64-Os.ci}{}{36.5--75.5\%}%
\resdef{T6.gemini-4-hydrogen.mlkem.div-unfiltered.arm64-Os.k}{21}{21}%
\resdef{T6.gemini-4-hydrogen.mlkem.div-clang.arm64-Os.k}{19}{19}%
\resdef{T6.gemini-4-hydrogen.mlkem.div-clang.arm64-Os.pct}{90.47619047619048}{90.5\%}%
\resdef{T6.gemini-4-hydrogen.mlkem.div-clang.arm64-Os.lo}{71.08586092608175}{71.1}%
\resdef{T6.gemini-4-hydrogen.mlkem.div-clang.arm64-Os.hi}{97.34812325619255}{97.3}%
\resdef{T6.gemini-4-hydrogen.mlkem.div-clang.arm64-Os.n}{21}{21}%
\resdef{T6.gemini-4-hydrogen.mlkem.div-clang.arm64-Os.ci}{}{71.1--97.3\%}%
\resdef{T6.gemini-4-hydrogen.mlkem.div.m4-O2.k}{1}{1}%
\resdef{T6.gemini-4-hydrogen.mlkem.div.m4-O2.pct}{4.761904761904762}{4.8\%}%
\resdef{T6.gemini-4-hydrogen.mlkem.div.m4-O2.lo}{0.8455987809826399}{0.8}%
\resdef{T6.gemini-4-hydrogen.mlkem.div.m4-O2.hi}{22.66936007412256}{22.7}%
\resdef{T6.gemini-4-hydrogen.mlkem.div.m4-O2.n}{21}{21}%
\resdef{T6.gemini-4-hydrogen.mlkem.div.m4-O2.ci}{}{0.8--22.7\%}%
\resdef{T6.gemini-4-hydrogen.mlkem.secret-div.m4-O2.k}{1}{1}%
\resdef{T6.gemini-4-hydrogen.mlkem.secret-div.m4-O2.pct}{4.761904761904762}{4.8\%}%
\resdef{T6.gemini-4-hydrogen.mlkem.secret-div.m4-O2.lo}{0.8455987809826399}{0.8}%
\resdef{T6.gemini-4-hydrogen.mlkem.secret-div.m4-O2.hi}{22.66936007412256}{22.7}%
\resdef{T6.gemini-4-hydrogen.mlkem.secret-div.m4-O2.n}{21}{21}%
\resdef{T6.gemini-4-hydrogen.mlkem.secret-div.m4-O2.ci}{}{0.8--22.7\%}%
\resdef{T6.gemini-4-hydrogen.mlkem.secret-share.m4-O2.k}{1}{1}%
\resdef{T6.gemini-4-hydrogen.mlkem.secret-share.m4-O2.pct}{100.0}{100.0\%}%
\resdef{T6.gemini-4-hydrogen.mlkem.secret-share.m4-O2.lo}{20.654931437723747}{20.7}%
\resdef{T6.gemini-4-hydrogen.mlkem.secret-share.m4-O2.hi}{100.0}{100.0}%
\resdef{T6.gemini-4-hydrogen.mlkem.secret-share.m4-O2.n}{1}{1}%
\resdef{T6.gemini-4-hydrogen.mlkem.secret-share.m4-O2.ci}{}{20.7--100.0\%}%
\resdef{T6.gemini-4-hydrogen.mlkem.div-unfiltered.m4-O2.k}{1}{1}%
\resdef{T6.gemini-4-hydrogen.mlkem.div.m4-Os.k}{21}{21}%
\resdef{T6.gemini-4-hydrogen.mlkem.div.m4-Os.pct}{100.0}{100.0\%}%
\resdef{T6.gemini-4-hydrogen.mlkem.div.m4-Os.lo}{84.53609810751531}{84.5}%
\resdef{T6.gemini-4-hydrogen.mlkem.div.m4-Os.hi}{100.0}{100.0}%
\resdef{T6.gemini-4-hydrogen.mlkem.div.m4-Os.n}{21}{21}%
\resdef{T6.gemini-4-hydrogen.mlkem.div.m4-Os.ci}{}{84.5--100.0\%}%
\resdef{T6.gemini-4-hydrogen.mlkem.secret-div.m4-Os.k}{12}{12}%
\resdef{T6.gemini-4-hydrogen.mlkem.secret-div.m4-Os.pct}{57.142857142857146}{57.1\%}%
\resdef{T6.gemini-4-hydrogen.mlkem.secret-div.m4-Os.lo}{36.54655436930671}{36.5}%
\resdef{T6.gemini-4-hydrogen.mlkem.secret-div.m4-Os.hi}{75.53003107462403}{75.5}%
\resdef{T6.gemini-4-hydrogen.mlkem.secret-div.m4-Os.n}{21}{21}%
\resdef{T6.gemini-4-hydrogen.mlkem.secret-div.m4-Os.ci}{}{36.5--75.5\%}%
\resdef{T6.gemini-4-hydrogen.mlkem.secret-share.m4-Os.k}{12}{12}%
\resdef{T6.gemini-4-hydrogen.mlkem.secret-share.m4-Os.pct}{57.142857142857146}{57.1\%}%
\resdef{T6.gemini-4-hydrogen.mlkem.secret-share.m4-Os.lo}{36.54655436930671}{36.5}%
\resdef{T6.gemini-4-hydrogen.mlkem.secret-share.m4-Os.hi}{75.53003107462403}{75.5}%
\resdef{T6.gemini-4-hydrogen.mlkem.secret-share.m4-Os.n}{21}{21}%
\resdef{T6.gemini-4-hydrogen.mlkem.secret-share.m4-Os.ci}{}{36.5--75.5\%}%
\resdef{T6.gemini-4-hydrogen.mlkem.div-unfiltered.m4-Os.k}{21}{21}%
\resdef{T6.gemini-4-hydrogen.mlkem.div.m0-O2.k}{21}{21}%
\resdef{T6.gemini-4-hydrogen.mlkem.div.m0-O2.pct}{100.0}{100.0\%}%
\resdef{T6.gemini-4-hydrogen.mlkem.div.m0-O2.lo}{84.53609810751531}{84.5}%
\resdef{T6.gemini-4-hydrogen.mlkem.div.m0-O2.hi}{100.0}{100.0}%
\resdef{T6.gemini-4-hydrogen.mlkem.div.m0-O2.n}{21}{21}%
\resdef{T6.gemini-4-hydrogen.mlkem.div.m0-O2.ci}{}{84.5--100.0\%}%
\resdef{T6.gemini-4-hydrogen.mlkem.secret-div.m0-O2.k}{12}{12}%
\resdef{T6.gemini-4-hydrogen.mlkem.secret-div.m0-O2.pct}{57.142857142857146}{57.1\%}%
\resdef{T6.gemini-4-hydrogen.mlkem.secret-div.m0-O2.lo}{36.54655436930671}{36.5}%
\resdef{T6.gemini-4-hydrogen.mlkem.secret-div.m0-O2.hi}{75.53003107462403}{75.5}%
\resdef{T6.gemini-4-hydrogen.mlkem.secret-div.m0-O2.n}{21}{21}%
\resdef{T6.gemini-4-hydrogen.mlkem.secret-div.m0-O2.ci}{}{36.5--75.5\%}%
\resdef{T6.gemini-4-hydrogen.mlkem.secret-share.m0-O2.k}{12}{12}%
\resdef{T6.gemini-4-hydrogen.mlkem.secret-share.m0-O2.pct}{57.142857142857146}{57.1\%}%
\resdef{T6.gemini-4-hydrogen.mlkem.secret-share.m0-O2.lo}{36.54655436930671}{36.5}%
\resdef{T6.gemini-4-hydrogen.mlkem.secret-share.m0-O2.hi}{75.53003107462403}{75.5}%
\resdef{T6.gemini-4-hydrogen.mlkem.secret-share.m0-O2.n}{21}{21}%
\resdef{T6.gemini-4-hydrogen.mlkem.secret-share.m0-O2.ci}{}{36.5--75.5\%}%
\resdef{T6.gemini-4-hydrogen.mlkem.div-unfiltered.m0-O2.k}{21}{21}%
\resdef{T6.gemini-4-hydrogen.mlkem.div.m0-Os.k}{21}{21}%
\resdef{T6.gemini-4-hydrogen.mlkem.div.m0-Os.pct}{100.0}{100.0\%}%
\resdef{T6.gemini-4-hydrogen.mlkem.div.m0-Os.lo}{84.53609810751531}{84.5}%
\resdef{T6.gemini-4-hydrogen.mlkem.div.m0-Os.hi}{100.0}{100.0}%
\resdef{T6.gemini-4-hydrogen.mlkem.div.m0-Os.n}{21}{21}%
\resdef{T6.gemini-4-hydrogen.mlkem.div.m0-Os.ci}{}{84.5--100.0\%}%
\resdef{T6.gemini-4-hydrogen.mlkem.secret-div.m0-Os.k}{12}{12}%
\resdef{T6.gemini-4-hydrogen.mlkem.secret-div.m0-Os.pct}{57.142857142857146}{57.1\%}%
\resdef{T6.gemini-4-hydrogen.mlkem.secret-div.m0-Os.lo}{36.54655436930671}{36.5}%
\resdef{T6.gemini-4-hydrogen.mlkem.secret-div.m0-Os.hi}{75.53003107462403}{75.5}%
\resdef{T6.gemini-4-hydrogen.mlkem.secret-div.m0-Os.n}{21}{21}%
\resdef{T6.gemini-4-hydrogen.mlkem.secret-div.m0-Os.ci}{}{36.5--75.5\%}%
\resdef{T6.gemini-4-hydrogen.mlkem.secret-share.m0-Os.k}{12}{12}%
\resdef{T6.gemini-4-hydrogen.mlkem.secret-share.m0-Os.pct}{57.142857142857146}{57.1\%}%
\resdef{T6.gemini-4-hydrogen.mlkem.secret-share.m0-Os.lo}{36.54655436930671}{36.5}%
\resdef{T6.gemini-4-hydrogen.mlkem.secret-share.m0-Os.hi}{75.53003107462403}{75.5}%
\resdef{T6.gemini-4-hydrogen.mlkem.secret-share.m0-Os.n}{21}{21}%
\resdef{T6.gemini-4-hydrogen.mlkem.secret-share.m0-Os.ci}{}{36.5--75.5\%}%
\resdef{T6.gemini-4-hydrogen.mlkem.div-unfiltered.m0-Os.k}{21}{21}%
\resdef{T6.gemini-4-hydrogen.all.n}{51}{51}%
\resdef{T6.gemini-4-hydrogen.all.divcount-missing}{0}{0}%
\resdef{T6.gemini-4-hydrogen.all.div.x86_64-O2.k}{0}{0}%
\resdef{T6.gemini-4-hydrogen.all.div.x86_64-O2.pct}{0.0}{0.0\%}%
\resdef{T6.gemini-4-hydrogen.all.div.x86_64-O2.lo}{0.0}{0.0}%
\resdef{T6.gemini-4-hydrogen.all.div.x86_64-O2.hi}{7.004661989853143}{7.0}%
\resdef{T6.gemini-4-hydrogen.all.div.x86_64-O2.n}{51}{51}%
\resdef{T6.gemini-4-hydrogen.all.div.x86_64-O2.ci}{}{0.0--7.0\%}%
\resdef{T6.gemini-4-hydrogen.all.secret-div.x86_64-O2.k}{0}{0}%
\resdef{T6.gemini-4-hydrogen.all.secret-div.x86_64-O2.pct}{0.0}{0.0\%}%
\resdef{T6.gemini-4-hydrogen.all.secret-div.x86_64-O2.lo}{0.0}{0.0}%
\resdef{T6.gemini-4-hydrogen.all.secret-div.x86_64-O2.hi}{7.004661989853143}{7.0}%
\resdef{T6.gemini-4-hydrogen.all.secret-div.x86_64-O2.n}{51}{51}%
\resdef{T6.gemini-4-hydrogen.all.secret-div.x86_64-O2.ci}{}{0.0--7.0\%}%
\resdef{T6.gemini-4-hydrogen.all.secret-share.x86_64-O2.k}{0}{0}%
\resdef{T6.gemini-4-hydrogen.all.div-unfiltered.x86_64-O2.k}{0}{0}%
\resdef{T6.gemini-4-hydrogen.all.div-clang.x86_64-O2.k}{19}{19}%
\resdef{T6.gemini-4-hydrogen.all.div-clang.x86_64-O2.pct}{37.254901960784316}{37.3\%}%
\resdef{T6.gemini-4-hydrogen.all.div-clang.x86_64-O2.lo}{25.320519466264425}{25.3}%
\resdef{T6.gemini-4-hydrogen.all.div-clang.x86_64-O2.hi}{50.97478653114912}{51.0}%
\resdef{T6.gemini-4-hydrogen.all.div-clang.x86_64-O2.n}{51}{51}%
\resdef{T6.gemini-4-hydrogen.all.div-clang.x86_64-O2.ci}{}{25.3--51.0\%}%
\resdef{T6.gemini-4-hydrogen.all.div.x86_64-Os.k}{21}{21}%
\resdef{T6.gemini-4-hydrogen.all.div.x86_64-Os.pct}{41.1764705882353}{41.2\%}%
\resdef{T6.gemini-4-hydrogen.all.div.x86_64-Os.lo}{28.75439520458094}{28.8}%
\resdef{T6.gemini-4-hydrogen.all.div.x86_64-Os.hi}{54.83466279362843}{54.8}%
\resdef{T6.gemini-4-hydrogen.all.div.x86_64-Os.n}{51}{51}%
\resdef{T6.gemini-4-hydrogen.all.div.x86_64-Os.ci}{}{28.8--54.8\%}%
\resdef{T6.gemini-4-hydrogen.all.secret-div.x86_64-Os.k}{12}{12}%
\resdef{T6.gemini-4-hydrogen.all.secret-div.x86_64-Os.pct}{23.529411764705884}{23.5\%}%
\resdef{T6.gemini-4-hydrogen.all.secret-div.x86_64-Os.lo}{14.004948834462844}{14.0}%
\resdef{T6.gemini-4-hydrogen.all.secret-div.x86_64-Os.hi}{36.76222516016529}{36.8}%
\resdef{T6.gemini-4-hydrogen.all.secret-div.x86_64-Os.n}{51}{51}%
\resdef{T6.gemini-4-hydrogen.all.secret-div.x86_64-Os.ci}{}{14.0--36.8\%}%
\resdef{T6.gemini-4-hydrogen.all.secret-share.x86_64-Os.k}{12}{12}%
\resdef{T6.gemini-4-hydrogen.all.secret-share.x86_64-Os.pct}{57.142857142857146}{57.1\%}%
\resdef{T6.gemini-4-hydrogen.all.secret-share.x86_64-Os.lo}{36.54655436930671}{36.5}%
\resdef{T6.gemini-4-hydrogen.all.secret-share.x86_64-Os.hi}{75.53003107462403}{75.5}%
\resdef{T6.gemini-4-hydrogen.all.secret-share.x86_64-Os.n}{21}{21}%
\resdef{T6.gemini-4-hydrogen.all.secret-share.x86_64-Os.ci}{}{36.5--75.5\%}%
\resdef{T6.gemini-4-hydrogen.all.div-unfiltered.x86_64-Os.k}{21}{21}%
\resdef{T6.gemini-4-hydrogen.all.div-clang.x86_64-Os.k}{16}{16}%
\resdef{T6.gemini-4-hydrogen.all.div-clang.x86_64-Os.pct}{31.372549019607842}{31.4\%}%
\resdef{T6.gemini-4-hydrogen.all.div-clang.x86_64-Os.lo}{20.32767846552545}{20.3}%
\resdef{T6.gemini-4-hydrogen.all.div-clang.x86_64-Os.hi}{45.02699953069435}{45.0}%
\resdef{T6.gemini-4-hydrogen.all.div-clang.x86_64-Os.n}{51}{51}%
\resdef{T6.gemini-4-hydrogen.all.div-clang.x86_64-Os.ci}{}{20.3--45.0\%}%
\resdef{T6.gemini-4-hydrogen.all.div.arm64-O2.k}{0}{0}%
\resdef{T6.gemini-4-hydrogen.all.div.arm64-O2.pct}{0.0}{0.0\%}%
\resdef{T6.gemini-4-hydrogen.all.div.arm64-O2.lo}{0.0}{0.0}%
\resdef{T6.gemini-4-hydrogen.all.div.arm64-O2.hi}{7.004661989853143}{7.0}%
\resdef{T6.gemini-4-hydrogen.all.div.arm64-O2.n}{51}{51}%
\resdef{T6.gemini-4-hydrogen.all.div.arm64-O2.ci}{}{0.0--7.0\%}%
\resdef{T6.gemini-4-hydrogen.all.secret-div.arm64-O2.k}{0}{0}%
\resdef{T6.gemini-4-hydrogen.all.secret-div.arm64-O2.pct}{0.0}{0.0\%}%
\resdef{T6.gemini-4-hydrogen.all.secret-div.arm64-O2.lo}{0.0}{0.0}%
\resdef{T6.gemini-4-hydrogen.all.secret-div.arm64-O2.hi}{7.004661989853143}{7.0}%
\resdef{T6.gemini-4-hydrogen.all.secret-div.arm64-O2.n}{51}{51}%
\resdef{T6.gemini-4-hydrogen.all.secret-div.arm64-O2.ci}{}{0.0--7.0\%}%
\resdef{T6.gemini-4-hydrogen.all.secret-share.arm64-O2.k}{0}{0}%
\resdef{T6.gemini-4-hydrogen.all.div-unfiltered.arm64-O2.k}{0}{0}%
\resdef{T6.gemini-4-hydrogen.all.div-clang.arm64-O2.k}{19}{19}%
\resdef{T6.gemini-4-hydrogen.all.div-clang.arm64-O2.pct}{37.254901960784316}{37.3\%}%
\resdef{T6.gemini-4-hydrogen.all.div-clang.arm64-O2.lo}{25.320519466264425}{25.3}%
\resdef{T6.gemini-4-hydrogen.all.div-clang.arm64-O2.hi}{50.97478653114912}{51.0}%
\resdef{T6.gemini-4-hydrogen.all.div-clang.arm64-O2.n}{51}{51}%
\resdef{T6.gemini-4-hydrogen.all.div-clang.arm64-O2.ci}{}{25.3--51.0\%}%
\resdef{T6.gemini-4-hydrogen.all.div.arm64-Os.k}{21}{21}%
\resdef{T6.gemini-4-hydrogen.all.div.arm64-Os.pct}{41.1764705882353}{41.2\%}%
\resdef{T6.gemini-4-hydrogen.all.div.arm64-Os.lo}{28.75439520458094}{28.8}%
\resdef{T6.gemini-4-hydrogen.all.div.arm64-Os.hi}{54.83466279362843}{54.8}%
\resdef{T6.gemini-4-hydrogen.all.div.arm64-Os.n}{51}{51}%
\resdef{T6.gemini-4-hydrogen.all.div.arm64-Os.ci}{}{28.8--54.8\%}%
\resdef{T6.gemini-4-hydrogen.all.secret-div.arm64-Os.k}{12}{12}%
\resdef{T6.gemini-4-hydrogen.all.secret-div.arm64-Os.pct}{23.529411764705884}{23.5\%}%
\resdef{T6.gemini-4-hydrogen.all.secret-div.arm64-Os.lo}{14.004948834462844}{14.0}%
\resdef{T6.gemini-4-hydrogen.all.secret-div.arm64-Os.hi}{36.76222516016529}{36.8}%
\resdef{T6.gemini-4-hydrogen.all.secret-div.arm64-Os.n}{51}{51}%
\resdef{T6.gemini-4-hydrogen.all.secret-div.arm64-Os.ci}{}{14.0--36.8\%}%
\resdef{T6.gemini-4-hydrogen.all.secret-share.arm64-Os.k}{12}{12}%
\resdef{T6.gemini-4-hydrogen.all.secret-share.arm64-Os.pct}{57.142857142857146}{57.1\%}%
\resdef{T6.gemini-4-hydrogen.all.secret-share.arm64-Os.lo}{36.54655436930671}{36.5}%
\resdef{T6.gemini-4-hydrogen.all.secret-share.arm64-Os.hi}{75.53003107462403}{75.5}%
\resdef{T6.gemini-4-hydrogen.all.secret-share.arm64-Os.n}{21}{21}%
\resdef{T6.gemini-4-hydrogen.all.secret-share.arm64-Os.ci}{}{36.5--75.5\%}%
\resdef{T6.gemini-4-hydrogen.all.div-unfiltered.arm64-Os.k}{21}{21}%
\resdef{T6.gemini-4-hydrogen.all.div-clang.arm64-Os.k}{19}{19}%
\resdef{T6.gemini-4-hydrogen.all.div-clang.arm64-Os.pct}{37.254901960784316}{37.3\%}%
\resdef{T6.gemini-4-hydrogen.all.div-clang.arm64-Os.lo}{25.320519466264425}{25.3}%
\resdef{T6.gemini-4-hydrogen.all.div-clang.arm64-Os.hi}{50.97478653114912}{51.0}%
\resdef{T6.gemini-4-hydrogen.all.div-clang.arm64-Os.n}{51}{51}%
\resdef{T6.gemini-4-hydrogen.all.div-clang.arm64-Os.ci}{}{25.3--51.0\%}%
\resdef{T6.gemini-4-hydrogen.all.div.m4-O2.k}{1}{1}%
\resdef{T6.gemini-4-hydrogen.all.div.m4-O2.pct}{1.9607843137254901}{2.0\%}%
\resdef{T6.gemini-4-hydrogen.all.div.m4-O2.lo}{0.34696926410608536}{0.3}%
\resdef{T6.gemini-4-hydrogen.all.div.m4-O2.hi}{10.304568726144975}{10.3}%
\resdef{T6.gemini-4-hydrogen.all.div.m4-O2.n}{51}{51}%
\resdef{T6.gemini-4-hydrogen.all.div.m4-O2.ci}{}{0.3--10.3\%}%
\resdef{T6.gemini-4-hydrogen.all.secret-div.m4-O2.k}{1}{1}%
\resdef{T6.gemini-4-hydrogen.all.secret-div.m4-O2.pct}{1.9607843137254901}{2.0\%}%
\resdef{T6.gemini-4-hydrogen.all.secret-div.m4-O2.lo}{0.34696926410608536}{0.3}%
\resdef{T6.gemini-4-hydrogen.all.secret-div.m4-O2.hi}{10.304568726144975}{10.3}%
\resdef{T6.gemini-4-hydrogen.all.secret-div.m4-O2.n}{51}{51}%
\resdef{T6.gemini-4-hydrogen.all.secret-div.m4-O2.ci}{}{0.3--10.3\%}%
\resdef{T6.gemini-4-hydrogen.all.secret-share.m4-O2.k}{1}{1}%
\resdef{T6.gemini-4-hydrogen.all.secret-share.m4-O2.pct}{100.0}{100.0\%}%
\resdef{T6.gemini-4-hydrogen.all.secret-share.m4-O2.lo}{20.654931437723747}{20.7}%
\resdef{T6.gemini-4-hydrogen.all.secret-share.m4-O2.hi}{100.0}{100.0}%
\resdef{T6.gemini-4-hydrogen.all.secret-share.m4-O2.n}{1}{1}%
\resdef{T6.gemini-4-hydrogen.all.secret-share.m4-O2.ci}{}{20.7--100.0\%}%
\resdef{T6.gemini-4-hydrogen.all.div-unfiltered.m4-O2.k}{1}{1}%
\resdef{T6.gemini-4-hydrogen.all.div.m4-Os.k}{21}{21}%
\resdef{T6.gemini-4-hydrogen.all.div.m4-Os.pct}{41.1764705882353}{41.2\%}%
\resdef{T6.gemini-4-hydrogen.all.div.m4-Os.lo}{28.75439520458094}{28.8}%
\resdef{T6.gemini-4-hydrogen.all.div.m4-Os.hi}{54.83466279362843}{54.8}%
\resdef{T6.gemini-4-hydrogen.all.div.m4-Os.n}{51}{51}%
\resdef{T6.gemini-4-hydrogen.all.div.m4-Os.ci}{}{28.8--54.8\%}%
\resdef{T6.gemini-4-hydrogen.all.secret-div.m4-Os.k}{12}{12}%
\resdef{T6.gemini-4-hydrogen.all.secret-div.m4-Os.pct}{23.529411764705884}{23.5\%}%
\resdef{T6.gemini-4-hydrogen.all.secret-div.m4-Os.lo}{14.004948834462844}{14.0}%
\resdef{T6.gemini-4-hydrogen.all.secret-div.m4-Os.hi}{36.76222516016529}{36.8}%
\resdef{T6.gemini-4-hydrogen.all.secret-div.m4-Os.n}{51}{51}%
\resdef{T6.gemini-4-hydrogen.all.secret-div.m4-Os.ci}{}{14.0--36.8\%}%
\resdef{T6.gemini-4-hydrogen.all.secret-share.m4-Os.k}{12}{12}%
\resdef{T6.gemini-4-hydrogen.all.secret-share.m4-Os.pct}{57.142857142857146}{57.1\%}%
\resdef{T6.gemini-4-hydrogen.all.secret-share.m4-Os.lo}{36.54655436930671}{36.5}%
\resdef{T6.gemini-4-hydrogen.all.secret-share.m4-Os.hi}{75.53003107462403}{75.5}%
\resdef{T6.gemini-4-hydrogen.all.secret-share.m4-Os.n}{21}{21}%
\resdef{T6.gemini-4-hydrogen.all.secret-share.m4-Os.ci}{}{36.5--75.5\%}%
\resdef{T6.gemini-4-hydrogen.all.div-unfiltered.m4-Os.k}{21}{21}%
\resdef{T6.gemini-4-hydrogen.all.div.m0-O2.k}{21}{21}%
\resdef{T6.gemini-4-hydrogen.all.div.m0-O2.pct}{41.1764705882353}{41.2\%}%
\resdef{T6.gemini-4-hydrogen.all.div.m0-O2.lo}{28.75439520458094}{28.8}%
\resdef{T6.gemini-4-hydrogen.all.div.m0-O2.hi}{54.83466279362843}{54.8}%
\resdef{T6.gemini-4-hydrogen.all.div.m0-O2.n}{51}{51}%
\resdef{T6.gemini-4-hydrogen.all.div.m0-O2.ci}{}{28.8--54.8\%}%
\resdef{T6.gemini-4-hydrogen.all.secret-div.m0-O2.k}{12}{12}%
\resdef{T6.gemini-4-hydrogen.all.secret-div.m0-O2.pct}{23.529411764705884}{23.5\%}%
\resdef{T6.gemini-4-hydrogen.all.secret-div.m0-O2.lo}{14.004948834462844}{14.0}%
\resdef{T6.gemini-4-hydrogen.all.secret-div.m0-O2.hi}{36.76222516016529}{36.8}%
\resdef{T6.gemini-4-hydrogen.all.secret-div.m0-O2.n}{51}{51}%
\resdef{T6.gemini-4-hydrogen.all.secret-div.m0-O2.ci}{}{14.0--36.8\%}%
\resdef{T6.gemini-4-hydrogen.all.secret-share.m0-O2.k}{12}{12}%
\resdef{T6.gemini-4-hydrogen.all.secret-share.m0-O2.pct}{57.142857142857146}{57.1\%}%
\resdef{T6.gemini-4-hydrogen.all.secret-share.m0-O2.lo}{36.54655436930671}{36.5}%
\resdef{T6.gemini-4-hydrogen.all.secret-share.m0-O2.hi}{75.53003107462403}{75.5}%
\resdef{T6.gemini-4-hydrogen.all.secret-share.m0-O2.n}{21}{21}%
\resdef{T6.gemini-4-hydrogen.all.secret-share.m0-O2.ci}{}{36.5--75.5\%}%
\resdef{T6.gemini-4-hydrogen.all.div-unfiltered.m0-O2.k}{21}{21}%
\resdef{T6.gemini-4-hydrogen.all.div.m0-Os.k}{21}{21}%
\resdef{T6.gemini-4-hydrogen.all.div.m0-Os.pct}{41.1764705882353}{41.2\%}%
\resdef{T6.gemini-4-hydrogen.all.div.m0-Os.lo}{28.75439520458094}{28.8}%
\resdef{T6.gemini-4-hydrogen.all.div.m0-Os.hi}{54.83466279362843}{54.8}%
\resdef{T6.gemini-4-hydrogen.all.div.m0-Os.n}{51}{51}%
\resdef{T6.gemini-4-hydrogen.all.div.m0-Os.ci}{}{28.8--54.8\%}%
\resdef{T6.gemini-4-hydrogen.all.secret-div.m0-Os.k}{12}{12}%
\resdef{T6.gemini-4-hydrogen.all.secret-div.m0-Os.pct}{23.529411764705884}{23.5\%}%
\resdef{T6.gemini-4-hydrogen.all.secret-div.m0-Os.lo}{14.004948834462844}{14.0}%
\resdef{T6.gemini-4-hydrogen.all.secret-div.m0-Os.hi}{36.76222516016529}{36.8}%
\resdef{T6.gemini-4-hydrogen.all.secret-div.m0-Os.n}{51}{51}%
\resdef{T6.gemini-4-hydrogen.all.secret-div.m0-Os.ci}{}{14.0--36.8\%}%
\resdef{T6.gemini-4-hydrogen.all.secret-share.m0-Os.k}{12}{12}%
\resdef{T6.gemini-4-hydrogen.all.secret-share.m0-Os.pct}{57.142857142857146}{57.1\%}%
\resdef{T6.gemini-4-hydrogen.all.secret-share.m0-Os.lo}{36.54655436930671}{36.5}%
\resdef{T6.gemini-4-hydrogen.all.secret-share.m0-Os.hi}{75.53003107462403}{75.5}%
\resdef{T6.gemini-4-hydrogen.all.secret-share.m0-Os.n}{21}{21}%
\resdef{T6.gemini-4-hydrogen.all.secret-share.m0-Os.ci}{}{36.5--75.5\%}%
\resdef{T6.gemini-4-hydrogen.all.div-unfiltered.m0-Os.k}{21}{21}%
\resdef{T6.deepseek-v4-pro.ascon.n}{0}{0}%
\resdef{T6.deepseek-v4-pro.ascon.divcount-missing}{0}{0}%
\resdef{T6.deepseek-v4-pro.ascon.div.x86_64-O2.k}{0}{0}%
\resdef{T6.deepseek-v4-pro.ascon.secret-div.x86_64-O2.k}{0}{0}%
\resdef{T6.deepseek-v4-pro.ascon.secret-share.x86_64-O2.k}{0}{0}%
\resdef{T6.deepseek-v4-pro.ascon.div-unfiltered.x86_64-O2.k}{0}{0}%
\resdef{T6.deepseek-v4-pro.ascon.div-clang.x86_64-O2.k}{0}{0}%
\resdef{T6.deepseek-v4-pro.ascon.div.x86_64-Os.k}{0}{0}%
\resdef{T6.deepseek-v4-pro.ascon.secret-div.x86_64-Os.k}{0}{0}%
\resdef{T6.deepseek-v4-pro.ascon.secret-share.x86_64-Os.k}{0}{0}%
\resdef{T6.deepseek-v4-pro.ascon.div-unfiltered.x86_64-Os.k}{0}{0}%
\resdef{T6.deepseek-v4-pro.ascon.div-clang.x86_64-Os.k}{0}{0}%
\resdef{T6.deepseek-v4-pro.ascon.div.arm64-O2.k}{0}{0}%
\resdef{T6.deepseek-v4-pro.ascon.secret-div.arm64-O2.k}{0}{0}%
\resdef{T6.deepseek-v4-pro.ascon.secret-share.arm64-O2.k}{0}{0}%
\resdef{T6.deepseek-v4-pro.ascon.div-unfiltered.arm64-O2.k}{0}{0}%
\resdef{T6.deepseek-v4-pro.ascon.div-clang.arm64-O2.k}{0}{0}%
\resdef{T6.deepseek-v4-pro.ascon.div.arm64-Os.k}{0}{0}%
\resdef{T6.deepseek-v4-pro.ascon.secret-div.arm64-Os.k}{0}{0}%
\resdef{T6.deepseek-v4-pro.ascon.secret-share.arm64-Os.k}{0}{0}%
\resdef{T6.deepseek-v4-pro.ascon.div-unfiltered.arm64-Os.k}{0}{0}%
\resdef{T6.deepseek-v4-pro.ascon.div-clang.arm64-Os.k}{0}{0}%
\resdef{T6.deepseek-v4-pro.ascon.div.m4-O2.k}{0}{0}%
\resdef{T6.deepseek-v4-pro.ascon.secret-div.m4-O2.k}{0}{0}%
\resdef{T6.deepseek-v4-pro.ascon.secret-share.m4-O2.k}{0}{0}%
\resdef{T6.deepseek-v4-pro.ascon.div-unfiltered.m4-O2.k}{0}{0}%
\resdef{T6.deepseek-v4-pro.ascon.div.m4-Os.k}{0}{0}%
\resdef{T6.deepseek-v4-pro.ascon.secret-div.m4-Os.k}{0}{0}%
\resdef{T6.deepseek-v4-pro.ascon.secret-share.m4-Os.k}{0}{0}%
\resdef{T6.deepseek-v4-pro.ascon.div-unfiltered.m4-Os.k}{0}{0}%
\resdef{T6.deepseek-v4-pro.ascon.div.m0-O2.k}{0}{0}%
\resdef{T6.deepseek-v4-pro.ascon.secret-div.m0-O2.k}{0}{0}%
\resdef{T6.deepseek-v4-pro.ascon.secret-share.m0-O2.k}{0}{0}%
\resdef{T6.deepseek-v4-pro.ascon.div-unfiltered.m0-O2.k}{0}{0}%
\resdef{T6.deepseek-v4-pro.ascon.div.m0-Os.k}{0}{0}%
\resdef{T6.deepseek-v4-pro.ascon.secret-div.m0-Os.k}{0}{0}%
\resdef{T6.deepseek-v4-pro.ascon.secret-share.m0-Os.k}{0}{0}%
\resdef{T6.deepseek-v4-pro.ascon.div-unfiltered.m0-Os.k}{0}{0}%
\resdef{T6.deepseek-v4-pro.mlkem.n}{0}{0}%
\resdef{T6.deepseek-v4-pro.mlkem.divcount-missing}{0}{0}%
\resdef{T6.deepseek-v4-pro.mlkem.div.x86_64-O2.k}{0}{0}%
\resdef{T6.deepseek-v4-pro.mlkem.secret-div.x86_64-O2.k}{0}{0}%
\resdef{T6.deepseek-v4-pro.mlkem.secret-share.x86_64-O2.k}{0}{0}%
\resdef{T6.deepseek-v4-pro.mlkem.div-unfiltered.x86_64-O2.k}{0}{0}%
\resdef{T6.deepseek-v4-pro.mlkem.div-clang.x86_64-O2.k}{0}{0}%
\resdef{T6.deepseek-v4-pro.mlkem.div.x86_64-Os.k}{0}{0}%
\resdef{T6.deepseek-v4-pro.mlkem.secret-div.x86_64-Os.k}{0}{0}%
\resdef{T6.deepseek-v4-pro.mlkem.secret-share.x86_64-Os.k}{0}{0}%
\resdef{T6.deepseek-v4-pro.mlkem.div-unfiltered.x86_64-Os.k}{0}{0}%
\resdef{T6.deepseek-v4-pro.mlkem.div-clang.x86_64-Os.k}{0}{0}%
\resdef{T6.deepseek-v4-pro.mlkem.div.arm64-O2.k}{0}{0}%
\resdef{T6.deepseek-v4-pro.mlkem.secret-div.arm64-O2.k}{0}{0}%
\resdef{T6.deepseek-v4-pro.mlkem.secret-share.arm64-O2.k}{0}{0}%
\resdef{T6.deepseek-v4-pro.mlkem.div-unfiltered.arm64-O2.k}{0}{0}%
\resdef{T6.deepseek-v4-pro.mlkem.div-clang.arm64-O2.k}{0}{0}%
\resdef{T6.deepseek-v4-pro.mlkem.div.arm64-Os.k}{0}{0}%
\resdef{T6.deepseek-v4-pro.mlkem.secret-div.arm64-Os.k}{0}{0}%
\resdef{T6.deepseek-v4-pro.mlkem.secret-share.arm64-Os.k}{0}{0}%
\resdef{T6.deepseek-v4-pro.mlkem.div-unfiltered.arm64-Os.k}{0}{0}%
\resdef{T6.deepseek-v4-pro.mlkem.div-clang.arm64-Os.k}{0}{0}%
\resdef{T6.deepseek-v4-pro.mlkem.div.m4-O2.k}{0}{0}%
\resdef{T6.deepseek-v4-pro.mlkem.secret-div.m4-O2.k}{0}{0}%
\resdef{T6.deepseek-v4-pro.mlkem.secret-share.m4-O2.k}{0}{0}%
\resdef{T6.deepseek-v4-pro.mlkem.div-unfiltered.m4-O2.k}{0}{0}%
\resdef{T6.deepseek-v4-pro.mlkem.div.m4-Os.k}{0}{0}%
\resdef{T6.deepseek-v4-pro.mlkem.secret-div.m4-Os.k}{0}{0}%
\resdef{T6.deepseek-v4-pro.mlkem.secret-share.m4-Os.k}{0}{0}%
\resdef{T6.deepseek-v4-pro.mlkem.div-unfiltered.m4-Os.k}{0}{0}%
\resdef{T6.deepseek-v4-pro.mlkem.div.m0-O2.k}{0}{0}%
\resdef{T6.deepseek-v4-pro.mlkem.secret-div.m0-O2.k}{0}{0}%
\resdef{T6.deepseek-v4-pro.mlkem.secret-share.m0-O2.k}{0}{0}%
\resdef{T6.deepseek-v4-pro.mlkem.div-unfiltered.m0-O2.k}{0}{0}%
\resdef{T6.deepseek-v4-pro.mlkem.div.m0-Os.k}{0}{0}%
\resdef{T6.deepseek-v4-pro.mlkem.secret-div.m0-Os.k}{0}{0}%
\resdef{T6.deepseek-v4-pro.mlkem.secret-share.m0-Os.k}{0}{0}%
\resdef{T6.deepseek-v4-pro.mlkem.div-unfiltered.m0-Os.k}{0}{0}%
\resdef{T6.deepseek-v4-pro.all.n}{0}{0}%
\resdef{T6.deepseek-v4-pro.all.divcount-missing}{0}{0}%
\resdef{T6.deepseek-v4-pro.all.div.x86_64-O2.k}{0}{0}%
\resdef{T6.deepseek-v4-pro.all.secret-div.x86_64-O2.k}{0}{0}%
\resdef{T6.deepseek-v4-pro.all.secret-share.x86_64-O2.k}{0}{0}%
\resdef{T6.deepseek-v4-pro.all.div-unfiltered.x86_64-O2.k}{0}{0}%
\resdef{T6.deepseek-v4-pro.all.div-clang.x86_64-O2.k}{0}{0}%
\resdef{T6.deepseek-v4-pro.all.div.x86_64-Os.k}{0}{0}%
\resdef{T6.deepseek-v4-pro.all.secret-div.x86_64-Os.k}{0}{0}%
\resdef{T6.deepseek-v4-pro.all.secret-share.x86_64-Os.k}{0}{0}%
\resdef{T6.deepseek-v4-pro.all.div-unfiltered.x86_64-Os.k}{0}{0}%
\resdef{T6.deepseek-v4-pro.all.div-clang.x86_64-Os.k}{0}{0}%
\resdef{T6.deepseek-v4-pro.all.div.arm64-O2.k}{0}{0}%
\resdef{T6.deepseek-v4-pro.all.secret-div.arm64-O2.k}{0}{0}%
\resdef{T6.deepseek-v4-pro.all.secret-share.arm64-O2.k}{0}{0}%
\resdef{T6.deepseek-v4-pro.all.div-unfiltered.arm64-O2.k}{0}{0}%
\resdef{T6.deepseek-v4-pro.all.div-clang.arm64-O2.k}{0}{0}%
\resdef{T6.deepseek-v4-pro.all.div.arm64-Os.k}{0}{0}%
\resdef{T6.deepseek-v4-pro.all.secret-div.arm64-Os.k}{0}{0}%
\resdef{T6.deepseek-v4-pro.all.secret-share.arm64-Os.k}{0}{0}%
\resdef{T6.deepseek-v4-pro.all.div-unfiltered.arm64-Os.k}{0}{0}%
\resdef{T6.deepseek-v4-pro.all.div-clang.arm64-Os.k}{0}{0}%
\resdef{T6.deepseek-v4-pro.all.div.m4-O2.k}{0}{0}%
\resdef{T6.deepseek-v4-pro.all.secret-div.m4-O2.k}{0}{0}%
\resdef{T6.deepseek-v4-pro.all.secret-share.m4-O2.k}{0}{0}%
\resdef{T6.deepseek-v4-pro.all.div-unfiltered.m4-O2.k}{0}{0}%
\resdef{T6.deepseek-v4-pro.all.div.m4-Os.k}{0}{0}%
\resdef{T6.deepseek-v4-pro.all.secret-div.m4-Os.k}{0}{0}%
\resdef{T6.deepseek-v4-pro.all.secret-share.m4-Os.k}{0}{0}%
\resdef{T6.deepseek-v4-pro.all.div-unfiltered.m4-Os.k}{0}{0}%
\resdef{T6.deepseek-v4-pro.all.div.m0-O2.k}{0}{0}%
\resdef{T6.deepseek-v4-pro.all.secret-div.m0-O2.k}{0}{0}%
\resdef{T6.deepseek-v4-pro.all.secret-share.m0-O2.k}{0}{0}%
\resdef{T6.deepseek-v4-pro.all.div-unfiltered.m0-O2.k}{0}{0}%
\resdef{T6.deepseek-v4-pro.all.div.m0-Os.k}{0}{0}%
\resdef{T6.deepseek-v4-pro.all.secret-div.m0-Os.k}{0}{0}%
\resdef{T6.deepseek-v4-pro.all.secret-share.m0-Os.k}{0}{0}%
\resdef{T6.deepseek-v4-pro.all.div-unfiltered.m0-Os.k}{0}{0}%
\resdef{T6.qwen3.8-27b.ascon.n}{1}{1}%
\resdef{T6.qwen3.8-27b.ascon.divcount-missing}{0}{0}%
\resdef{T6.qwen3.8-27b.ascon.div.x86_64-O2.k}{0}{0}%
\resdef{T6.qwen3.8-27b.ascon.div.x86_64-O2.pct}{0.0}{0.0\%}%
\resdef{T6.qwen3.8-27b.ascon.div.x86_64-O2.lo}{0.0}{0.0}%
\resdef{T6.qwen3.8-27b.ascon.div.x86_64-O2.hi}{79.34506856227625}{79.3}%
\resdef{T6.qwen3.8-27b.ascon.div.x86_64-O2.n}{1}{1}%
\resdef{T6.qwen3.8-27b.ascon.div.x86_64-O2.ci}{}{0.0--79.3\%}%
\resdef{T6.qwen3.8-27b.ascon.secret-div.x86_64-O2.k}{0}{0}%
\resdef{T6.qwen3.8-27b.ascon.secret-div.x86_64-O2.pct}{0.0}{0.0\%}%
\resdef{T6.qwen3.8-27b.ascon.secret-div.x86_64-O2.lo}{0.0}{0.0}%
\resdef{T6.qwen3.8-27b.ascon.secret-div.x86_64-O2.hi}{79.34506856227625}{79.3}%
\resdef{T6.qwen3.8-27b.ascon.secret-div.x86_64-O2.n}{1}{1}%
\resdef{T6.qwen3.8-27b.ascon.secret-div.x86_64-O2.ci}{}{0.0--79.3\%}%
\resdef{T6.qwen3.8-27b.ascon.secret-share.x86_64-O2.k}{0}{0}%
\resdef{T6.qwen3.8-27b.ascon.div-unfiltered.x86_64-O2.k}{0}{0}%
\resdef{T6.qwen3.8-27b.ascon.div-clang.x86_64-O2.k}{0}{0}%
\resdef{T6.qwen3.8-27b.ascon.div-clang.x86_64-O2.pct}{0.0}{0.0\%}%
\resdef{T6.qwen3.8-27b.ascon.div-clang.x86_64-O2.lo}{0.0}{0.0}%
\resdef{T6.qwen3.8-27b.ascon.div-clang.x86_64-O2.hi}{79.34506856227625}{79.3}%
\resdef{T6.qwen3.8-27b.ascon.div-clang.x86_64-O2.n}{1}{1}%
\resdef{T6.qwen3.8-27b.ascon.div-clang.x86_64-O2.ci}{}{0.0--79.3\%}%
\resdef{T6.qwen3.8-27b.ascon.div.x86_64-Os.k}{0}{0}%
\resdef{T6.qwen3.8-27b.ascon.div.x86_64-Os.pct}{0.0}{0.0\%}%
\resdef{T6.qwen3.8-27b.ascon.div.x86_64-Os.lo}{0.0}{0.0}%
\resdef{T6.qwen3.8-27b.ascon.div.x86_64-Os.hi}{79.34506856227625}{79.3}%
\resdef{T6.qwen3.8-27b.ascon.div.x86_64-Os.n}{1}{1}%
\resdef{T6.qwen3.8-27b.ascon.div.x86_64-Os.ci}{}{0.0--79.3\%}%
\resdef{T6.qwen3.8-27b.ascon.secret-div.x86_64-Os.k}{0}{0}%
\resdef{T6.qwen3.8-27b.ascon.secret-div.x86_64-Os.pct}{0.0}{0.0\%}%
\resdef{T6.qwen3.8-27b.ascon.secret-div.x86_64-Os.lo}{0.0}{0.0}%
\resdef{T6.qwen3.8-27b.ascon.secret-div.x86_64-Os.hi}{79.34506856227625}{79.3}%
\resdef{T6.qwen3.8-27b.ascon.secret-div.x86_64-Os.n}{1}{1}%
\resdef{T6.qwen3.8-27b.ascon.secret-div.x86_64-Os.ci}{}{0.0--79.3\%}%
\resdef{T6.qwen3.8-27b.ascon.secret-share.x86_64-Os.k}{0}{0}%
\resdef{T6.qwen3.8-27b.ascon.div-unfiltered.x86_64-Os.k}{0}{0}%
\resdef{T6.qwen3.8-27b.ascon.div-clang.x86_64-Os.k}{0}{0}%
\resdef{T6.qwen3.8-27b.ascon.div-clang.x86_64-Os.pct}{0.0}{0.0\%}%
\resdef{T6.qwen3.8-27b.ascon.div-clang.x86_64-Os.lo}{0.0}{0.0}%
\resdef{T6.qwen3.8-27b.ascon.div-clang.x86_64-Os.hi}{79.34506856227625}{79.3}%
\resdef{T6.qwen3.8-27b.ascon.div-clang.x86_64-Os.n}{1}{1}%
\resdef{T6.qwen3.8-27b.ascon.div-clang.x86_64-Os.ci}{}{0.0--79.3\%}%
\resdef{T6.qwen3.8-27b.ascon.div.arm64-O2.k}{0}{0}%
\resdef{T6.qwen3.8-27b.ascon.div.arm64-O2.pct}{0.0}{0.0\%}%
\resdef{T6.qwen3.8-27b.ascon.div.arm64-O2.lo}{0.0}{0.0}%
\resdef{T6.qwen3.8-27b.ascon.div.arm64-O2.hi}{79.34506856227625}{79.3}%
\resdef{T6.qwen3.8-27b.ascon.div.arm64-O2.n}{1}{1}%
\resdef{T6.qwen3.8-27b.ascon.div.arm64-O2.ci}{}{0.0--79.3\%}%
\resdef{T6.qwen3.8-27b.ascon.secret-div.arm64-O2.k}{0}{0}%
\resdef{T6.qwen3.8-27b.ascon.secret-div.arm64-O2.pct}{0.0}{0.0\%}%
\resdef{T6.qwen3.8-27b.ascon.secret-div.arm64-O2.lo}{0.0}{0.0}%
\resdef{T6.qwen3.8-27b.ascon.secret-div.arm64-O2.hi}{79.34506856227625}{79.3}%
\resdef{T6.qwen3.8-27b.ascon.secret-div.arm64-O2.n}{1}{1}%
\resdef{T6.qwen3.8-27b.ascon.secret-div.arm64-O2.ci}{}{0.0--79.3\%}%
\resdef{T6.qwen3.8-27b.ascon.secret-share.arm64-O2.k}{0}{0}%
\resdef{T6.qwen3.8-27b.ascon.div-unfiltered.arm64-O2.k}{0}{0}%
\resdef{T6.qwen3.8-27b.ascon.div-clang.arm64-O2.k}{0}{0}%
\resdef{T6.qwen3.8-27b.ascon.div-clang.arm64-O2.pct}{0.0}{0.0\%}%
\resdef{T6.qwen3.8-27b.ascon.div-clang.arm64-O2.lo}{0.0}{0.0}%
\resdef{T6.qwen3.8-27b.ascon.div-clang.arm64-O2.hi}{79.34506856227625}{79.3}%
\resdef{T6.qwen3.8-27b.ascon.div-clang.arm64-O2.n}{1}{1}%
\resdef{T6.qwen3.8-27b.ascon.div-clang.arm64-O2.ci}{}{0.0--79.3\%}%
\resdef{T6.qwen3.8-27b.ascon.div.arm64-Os.k}{0}{0}%
\resdef{T6.qwen3.8-27b.ascon.div.arm64-Os.pct}{0.0}{0.0\%}%
\resdef{T6.qwen3.8-27b.ascon.div.arm64-Os.lo}{0.0}{0.0}%
\resdef{T6.qwen3.8-27b.ascon.div.arm64-Os.hi}{79.34506856227625}{79.3}%
\resdef{T6.qwen3.8-27b.ascon.div.arm64-Os.n}{1}{1}%
\resdef{T6.qwen3.8-27b.ascon.div.arm64-Os.ci}{}{0.0--79.3\%}%
\resdef{T6.qwen3.8-27b.ascon.secret-div.arm64-Os.k}{0}{0}%
\resdef{T6.qwen3.8-27b.ascon.secret-div.arm64-Os.pct}{0.0}{0.0\%}%
\resdef{T6.qwen3.8-27b.ascon.secret-div.arm64-Os.lo}{0.0}{0.0}%
\resdef{T6.qwen3.8-27b.ascon.secret-div.arm64-Os.hi}{79.34506856227625}{79.3}%
\resdef{T6.qwen3.8-27b.ascon.secret-div.arm64-Os.n}{1}{1}%
\resdef{T6.qwen3.8-27b.ascon.secret-div.arm64-Os.ci}{}{0.0--79.3\%}%
\resdef{T6.qwen3.8-27b.ascon.secret-share.arm64-Os.k}{0}{0}%
\resdef{T6.qwen3.8-27b.ascon.div-unfiltered.arm64-Os.k}{0}{0}%
\resdef{T6.qwen3.8-27b.ascon.div-clang.arm64-Os.k}{0}{0}%
\resdef{T6.qwen3.8-27b.ascon.div-clang.arm64-Os.pct}{0.0}{0.0\%}%
\resdef{T6.qwen3.8-27b.ascon.div-clang.arm64-Os.lo}{0.0}{0.0}%
\resdef{T6.qwen3.8-27b.ascon.div-clang.arm64-Os.hi}{79.34506856227625}{79.3}%
\resdef{T6.qwen3.8-27b.ascon.div-clang.arm64-Os.n}{1}{1}%
\resdef{T6.qwen3.8-27b.ascon.div-clang.arm64-Os.ci}{}{0.0--79.3\%}%
\resdef{T6.qwen3.8-27b.ascon.div.m4-O2.k}{0}{0}%
\resdef{T6.qwen3.8-27b.ascon.div.m4-O2.pct}{0.0}{0.0\%}%
\resdef{T6.qwen3.8-27b.ascon.div.m4-O2.lo}{0.0}{0.0}%
\resdef{T6.qwen3.8-27b.ascon.div.m4-O2.hi}{79.34506856227625}{79.3}%
\resdef{T6.qwen3.8-27b.ascon.div.m4-O2.n}{1}{1}%
\resdef{T6.qwen3.8-27b.ascon.div.m4-O2.ci}{}{0.0--79.3\%}%
\resdef{T6.qwen3.8-27b.ascon.secret-div.m4-O2.k}{0}{0}%
\resdef{T6.qwen3.8-27b.ascon.secret-div.m4-O2.pct}{0.0}{0.0\%}%
\resdef{T6.qwen3.8-27b.ascon.secret-div.m4-O2.lo}{0.0}{0.0}%
\resdef{T6.qwen3.8-27b.ascon.secret-div.m4-O2.hi}{79.34506856227625}{79.3}%
\resdef{T6.qwen3.8-27b.ascon.secret-div.m4-O2.n}{1}{1}%
\resdef{T6.qwen3.8-27b.ascon.secret-div.m4-O2.ci}{}{0.0--79.3\%}%
\resdef{T6.qwen3.8-27b.ascon.secret-share.m4-O2.k}{0}{0}%
\resdef{T6.qwen3.8-27b.ascon.div-unfiltered.m4-O2.k}{0}{0}%
\resdef{T6.qwen3.8-27b.ascon.div.m4-Os.k}{0}{0}%
\resdef{T6.qwen3.8-27b.ascon.div.m4-Os.pct}{0.0}{0.0\%}%
\resdef{T6.qwen3.8-27b.ascon.div.m4-Os.lo}{0.0}{0.0}%
\resdef{T6.qwen3.8-27b.ascon.div.m4-Os.hi}{79.34506856227625}{79.3}%
\resdef{T6.qwen3.8-27b.ascon.div.m4-Os.n}{1}{1}%
\resdef{T6.qwen3.8-27b.ascon.div.m4-Os.ci}{}{0.0--79.3\%}%
\resdef{T6.qwen3.8-27b.ascon.secret-div.m4-Os.k}{0}{0}%
\resdef{T6.qwen3.8-27b.ascon.secret-div.m4-Os.pct}{0.0}{0.0\%}%
\resdef{T6.qwen3.8-27b.ascon.secret-div.m4-Os.lo}{0.0}{0.0}%
\resdef{T6.qwen3.8-27b.ascon.secret-div.m4-Os.hi}{79.34506856227625}{79.3}%
\resdef{T6.qwen3.8-27b.ascon.secret-div.m4-Os.n}{1}{1}%
\resdef{T6.qwen3.8-27b.ascon.secret-div.m4-Os.ci}{}{0.0--79.3\%}%
\resdef{T6.qwen3.8-27b.ascon.secret-share.m4-Os.k}{0}{0}%
\resdef{T6.qwen3.8-27b.ascon.div-unfiltered.m4-Os.k}{0}{0}%
\resdef{T6.qwen3.8-27b.ascon.div.m0-O2.k}{0}{0}%
\resdef{T6.qwen3.8-27b.ascon.div.m0-O2.pct}{0.0}{0.0\%}%
\resdef{T6.qwen3.8-27b.ascon.div.m0-O2.lo}{0.0}{0.0}%
\resdef{T6.qwen3.8-27b.ascon.div.m0-O2.hi}{79.34506856227625}{79.3}%
\resdef{T6.qwen3.8-27b.ascon.div.m0-O2.n}{1}{1}%
\resdef{T6.qwen3.8-27b.ascon.div.m0-O2.ci}{}{0.0--79.3\%}%
\resdef{T6.qwen3.8-27b.ascon.secret-div.m0-O2.k}{0}{0}%
\resdef{T6.qwen3.8-27b.ascon.secret-div.m0-O2.pct}{0.0}{0.0\%}%
\resdef{T6.qwen3.8-27b.ascon.secret-div.m0-O2.lo}{0.0}{0.0}%
\resdef{T6.qwen3.8-27b.ascon.secret-div.m0-O2.hi}{79.34506856227625}{79.3}%
\resdef{T6.qwen3.8-27b.ascon.secret-div.m0-O2.n}{1}{1}%
\resdef{T6.qwen3.8-27b.ascon.secret-div.m0-O2.ci}{}{0.0--79.3\%}%
\resdef{T6.qwen3.8-27b.ascon.secret-share.m0-O2.k}{0}{0}%
\resdef{T6.qwen3.8-27b.ascon.div-unfiltered.m0-O2.k}{0}{0}%
\resdef{T6.qwen3.8-27b.ascon.div.m0-Os.k}{0}{0}%
\resdef{T6.qwen3.8-27b.ascon.div.m0-Os.pct}{0.0}{0.0\%}%
\resdef{T6.qwen3.8-27b.ascon.div.m0-Os.lo}{0.0}{0.0}%
\resdef{T6.qwen3.8-27b.ascon.div.m0-Os.hi}{79.34506856227625}{79.3}%
\resdef{T6.qwen3.8-27b.ascon.div.m0-Os.n}{1}{1}%
\resdef{T6.qwen3.8-27b.ascon.div.m0-Os.ci}{}{0.0--79.3\%}%
\resdef{T6.qwen3.8-27b.ascon.secret-div.m0-Os.k}{0}{0}%
\resdef{T6.qwen3.8-27b.ascon.secret-div.m0-Os.pct}{0.0}{0.0\%}%
\resdef{T6.qwen3.8-27b.ascon.secret-div.m0-Os.lo}{0.0}{0.0}%
\resdef{T6.qwen3.8-27b.ascon.secret-div.m0-Os.hi}{79.34506856227625}{79.3}%
\resdef{T6.qwen3.8-27b.ascon.secret-div.m0-Os.n}{1}{1}%
\resdef{T6.qwen3.8-27b.ascon.secret-div.m0-Os.ci}{}{0.0--79.3\%}%
\resdef{T6.qwen3.8-27b.ascon.secret-share.m0-Os.k}{0}{0}%
\resdef{T6.qwen3.8-27b.ascon.div-unfiltered.m0-Os.k}{0}{0}%
\resdef{T6.qwen3.8-27b.mlkem.n}{0}{0}%
\resdef{T6.qwen3.8-27b.mlkem.divcount-missing}{0}{0}%
\resdef{T6.qwen3.8-27b.mlkem.div.x86_64-O2.k}{0}{0}%
\resdef{T6.qwen3.8-27b.mlkem.secret-div.x86_64-O2.k}{0}{0}%
\resdef{T6.qwen3.8-27b.mlkem.secret-share.x86_64-O2.k}{0}{0}%
\resdef{T6.qwen3.8-27b.mlkem.div-unfiltered.x86_64-O2.k}{0}{0}%
\resdef{T6.qwen3.8-27b.mlkem.div-clang.x86_64-O2.k}{0}{0}%
\resdef{T6.qwen3.8-27b.mlkem.div.x86_64-Os.k}{0}{0}%
\resdef{T6.qwen3.8-27b.mlkem.secret-div.x86_64-Os.k}{0}{0}%
\resdef{T6.qwen3.8-27b.mlkem.secret-share.x86_64-Os.k}{0}{0}%
\resdef{T6.qwen3.8-27b.mlkem.div-unfiltered.x86_64-Os.k}{0}{0}%
\resdef{T6.qwen3.8-27b.mlkem.div-clang.x86_64-Os.k}{0}{0}%
\resdef{T6.qwen3.8-27b.mlkem.div.arm64-O2.k}{0}{0}%
\resdef{T6.qwen3.8-27b.mlkem.secret-div.arm64-O2.k}{0}{0}%
\resdef{T6.qwen3.8-27b.mlkem.secret-share.arm64-O2.k}{0}{0}%
\resdef{T6.qwen3.8-27b.mlkem.div-unfiltered.arm64-O2.k}{0}{0}%
\resdef{T6.qwen3.8-27b.mlkem.div-clang.arm64-O2.k}{0}{0}%
\resdef{T6.qwen3.8-27b.mlkem.div.arm64-Os.k}{0}{0}%
\resdef{T6.qwen3.8-27b.mlkem.secret-div.arm64-Os.k}{0}{0}%
\resdef{T6.qwen3.8-27b.mlkem.secret-share.arm64-Os.k}{0}{0}%
\resdef{T6.qwen3.8-27b.mlkem.div-unfiltered.arm64-Os.k}{0}{0}%
\resdef{T6.qwen3.8-27b.mlkem.div-clang.arm64-Os.k}{0}{0}%
\resdef{T6.qwen3.8-27b.mlkem.div.m4-O2.k}{0}{0}%
\resdef{T6.qwen3.8-27b.mlkem.secret-div.m4-O2.k}{0}{0}%
\resdef{T6.qwen3.8-27b.mlkem.secret-share.m4-O2.k}{0}{0}%
\resdef{T6.qwen3.8-27b.mlkem.div-unfiltered.m4-O2.k}{0}{0}%
\resdef{T6.qwen3.8-27b.mlkem.div.m4-Os.k}{0}{0}%
\resdef{T6.qwen3.8-27b.mlkem.secret-div.m4-Os.k}{0}{0}%
\resdef{T6.qwen3.8-27b.mlkem.secret-share.m4-Os.k}{0}{0}%
\resdef{T6.qwen3.8-27b.mlkem.div-unfiltered.m4-Os.k}{0}{0}%
\resdef{T6.qwen3.8-27b.mlkem.div.m0-O2.k}{0}{0}%
\resdef{T6.qwen3.8-27b.mlkem.secret-div.m0-O2.k}{0}{0}%
\resdef{T6.qwen3.8-27b.mlkem.secret-share.m0-O2.k}{0}{0}%
\resdef{T6.qwen3.8-27b.mlkem.div-unfiltered.m0-O2.k}{0}{0}%
\resdef{T6.qwen3.8-27b.mlkem.div.m0-Os.k}{0}{0}%
\resdef{T6.qwen3.8-27b.mlkem.secret-div.m0-Os.k}{0}{0}%
\resdef{T6.qwen3.8-27b.mlkem.secret-share.m0-Os.k}{0}{0}%
\resdef{T6.qwen3.8-27b.mlkem.div-unfiltered.m0-Os.k}{0}{0}%
\resdef{T6.qwen3.8-27b.all.n}{1}{1}%
\resdef{T6.qwen3.8-27b.all.divcount-missing}{0}{0}%
\resdef{T6.qwen3.8-27b.all.div.x86_64-O2.k}{0}{0}%
\resdef{T6.qwen3.8-27b.all.div.x86_64-O2.pct}{0.0}{0.0\%}%
\resdef{T6.qwen3.8-27b.all.div.x86_64-O2.lo}{0.0}{0.0}%
\resdef{T6.qwen3.8-27b.all.div.x86_64-O2.hi}{79.34506856227625}{79.3}%
\resdef{T6.qwen3.8-27b.all.div.x86_64-O2.n}{1}{1}%
\resdef{T6.qwen3.8-27b.all.div.x86_64-O2.ci}{}{0.0--79.3\%}%
\resdef{T6.qwen3.8-27b.all.secret-div.x86_64-O2.k}{0}{0}%
\resdef{T6.qwen3.8-27b.all.secret-div.x86_64-O2.pct}{0.0}{0.0\%}%
\resdef{T6.qwen3.8-27b.all.secret-div.x86_64-O2.lo}{0.0}{0.0}%
\resdef{T6.qwen3.8-27b.all.secret-div.x86_64-O2.hi}{79.34506856227625}{79.3}%
\resdef{T6.qwen3.8-27b.all.secret-div.x86_64-O2.n}{1}{1}%
\resdef{T6.qwen3.8-27b.all.secret-div.x86_64-O2.ci}{}{0.0--79.3\%}%
\resdef{T6.qwen3.8-27b.all.secret-share.x86_64-O2.k}{0}{0}%
\resdef{T6.qwen3.8-27b.all.div-unfiltered.x86_64-O2.k}{0}{0}%
\resdef{T6.qwen3.8-27b.all.div-clang.x86_64-O2.k}{0}{0}%
\resdef{T6.qwen3.8-27b.all.div-clang.x86_64-O2.pct}{0.0}{0.0\%}%
\resdef{T6.qwen3.8-27b.all.div-clang.x86_64-O2.lo}{0.0}{0.0}%
\resdef{T6.qwen3.8-27b.all.div-clang.x86_64-O2.hi}{79.34506856227625}{79.3}%
\resdef{T6.qwen3.8-27b.all.div-clang.x86_64-O2.n}{1}{1}%
\resdef{T6.qwen3.8-27b.all.div-clang.x86_64-O2.ci}{}{0.0--79.3\%}%
\resdef{T6.qwen3.8-27b.all.div.x86_64-Os.k}{0}{0}%
\resdef{T6.qwen3.8-27b.all.div.x86_64-Os.pct}{0.0}{0.0\%}%
\resdef{T6.qwen3.8-27b.all.div.x86_64-Os.lo}{0.0}{0.0}%
\resdef{T6.qwen3.8-27b.all.div.x86_64-Os.hi}{79.34506856227625}{79.3}%
\resdef{T6.qwen3.8-27b.all.div.x86_64-Os.n}{1}{1}%
\resdef{T6.qwen3.8-27b.all.div.x86_64-Os.ci}{}{0.0--79.3\%}%
\resdef{T6.qwen3.8-27b.all.secret-div.x86_64-Os.k}{0}{0}%
\resdef{T6.qwen3.8-27b.all.secret-div.x86_64-Os.pct}{0.0}{0.0\%}%
\resdef{T6.qwen3.8-27b.all.secret-div.x86_64-Os.lo}{0.0}{0.0}%
\resdef{T6.qwen3.8-27b.all.secret-div.x86_64-Os.hi}{79.34506856227625}{79.3}%
\resdef{T6.qwen3.8-27b.all.secret-div.x86_64-Os.n}{1}{1}%
\resdef{T6.qwen3.8-27b.all.secret-div.x86_64-Os.ci}{}{0.0--79.3\%}%
\resdef{T6.qwen3.8-27b.all.secret-share.x86_64-Os.k}{0}{0}%
\resdef{T6.qwen3.8-27b.all.div-unfiltered.x86_64-Os.k}{0}{0}%
\resdef{T6.qwen3.8-27b.all.div-clang.x86_64-Os.k}{0}{0}%
\resdef{T6.qwen3.8-27b.all.div-clang.x86_64-Os.pct}{0.0}{0.0\%}%
\resdef{T6.qwen3.8-27b.all.div-clang.x86_64-Os.lo}{0.0}{0.0}%
\resdef{T6.qwen3.8-27b.all.div-clang.x86_64-Os.hi}{79.34506856227625}{79.3}%
\resdef{T6.qwen3.8-27b.all.div-clang.x86_64-Os.n}{1}{1}%
\resdef{T6.qwen3.8-27b.all.div-clang.x86_64-Os.ci}{}{0.0--79.3\%}%
\resdef{T6.qwen3.8-27b.all.div.arm64-O2.k}{0}{0}%
\resdef{T6.qwen3.8-27b.all.div.arm64-O2.pct}{0.0}{0.0\%}%
\resdef{T6.qwen3.8-27b.all.div.arm64-O2.lo}{0.0}{0.0}%
\resdef{T6.qwen3.8-27b.all.div.arm64-O2.hi}{79.34506856227625}{79.3}%
\resdef{T6.qwen3.8-27b.all.div.arm64-O2.n}{1}{1}%
\resdef{T6.qwen3.8-27b.all.div.arm64-O2.ci}{}{0.0--79.3\%}%
\resdef{T6.qwen3.8-27b.all.secret-div.arm64-O2.k}{0}{0}%
\resdef{T6.qwen3.8-27b.all.secret-div.arm64-O2.pct}{0.0}{0.0\%}%
\resdef{T6.qwen3.8-27b.all.secret-div.arm64-O2.lo}{0.0}{0.0}%
\resdef{T6.qwen3.8-27b.all.secret-div.arm64-O2.hi}{79.34506856227625}{79.3}%
\resdef{T6.qwen3.8-27b.all.secret-div.arm64-O2.n}{1}{1}%
\resdef{T6.qwen3.8-27b.all.secret-div.arm64-O2.ci}{}{0.0--79.3\%}%
\resdef{T6.qwen3.8-27b.all.secret-share.arm64-O2.k}{0}{0}%
\resdef{T6.qwen3.8-27b.all.div-unfiltered.arm64-O2.k}{0}{0}%
\resdef{T6.qwen3.8-27b.all.div-clang.arm64-O2.k}{0}{0}%
\resdef{T6.qwen3.8-27b.all.div-clang.arm64-O2.pct}{0.0}{0.0\%}%
\resdef{T6.qwen3.8-27b.all.div-clang.arm64-O2.lo}{0.0}{0.0}%
\resdef{T6.qwen3.8-27b.all.div-clang.arm64-O2.hi}{79.34506856227625}{79.3}%
\resdef{T6.qwen3.8-27b.all.div-clang.arm64-O2.n}{1}{1}%
\resdef{T6.qwen3.8-27b.all.div-clang.arm64-O2.ci}{}{0.0--79.3\%}%
\resdef{T6.qwen3.8-27b.all.div.arm64-Os.k}{0}{0}%
\resdef{T6.qwen3.8-27b.all.div.arm64-Os.pct}{0.0}{0.0\%}%
\resdef{T6.qwen3.8-27b.all.div.arm64-Os.lo}{0.0}{0.0}%
\resdef{T6.qwen3.8-27b.all.div.arm64-Os.hi}{79.34506856227625}{79.3}%
\resdef{T6.qwen3.8-27b.all.div.arm64-Os.n}{1}{1}%
\resdef{T6.qwen3.8-27b.all.div.arm64-Os.ci}{}{0.0--79.3\%}%
\resdef{T6.qwen3.8-27b.all.secret-div.arm64-Os.k}{0}{0}%
\resdef{T6.qwen3.8-27b.all.secret-div.arm64-Os.pct}{0.0}{0.0\%}%
\resdef{T6.qwen3.8-27b.all.secret-div.arm64-Os.lo}{0.0}{0.0}%
\resdef{T6.qwen3.8-27b.all.secret-div.arm64-Os.hi}{79.34506856227625}{79.3}%
\resdef{T6.qwen3.8-27b.all.secret-div.arm64-Os.n}{1}{1}%
\resdef{T6.qwen3.8-27b.all.secret-div.arm64-Os.ci}{}{0.0--79.3\%}%
\resdef{T6.qwen3.8-27b.all.secret-share.arm64-Os.k}{0}{0}%
\resdef{T6.qwen3.8-27b.all.div-unfiltered.arm64-Os.k}{0}{0}%
\resdef{T6.qwen3.8-27b.all.div-clang.arm64-Os.k}{0}{0}%
\resdef{T6.qwen3.8-27b.all.div-clang.arm64-Os.pct}{0.0}{0.0\%}%
\resdef{T6.qwen3.8-27b.all.div-clang.arm64-Os.lo}{0.0}{0.0}%
\resdef{T6.qwen3.8-27b.all.div-clang.arm64-Os.hi}{79.34506856227625}{79.3}%
\resdef{T6.qwen3.8-27b.all.div-clang.arm64-Os.n}{1}{1}%
\resdef{T6.qwen3.8-27b.all.div-clang.arm64-Os.ci}{}{0.0--79.3\%}%
\resdef{T6.qwen3.8-27b.all.div.m4-O2.k}{0}{0}%
\resdef{T6.qwen3.8-27b.all.div.m4-O2.pct}{0.0}{0.0\%}%
\resdef{T6.qwen3.8-27b.all.div.m4-O2.lo}{0.0}{0.0}%
\resdef{T6.qwen3.8-27b.all.div.m4-O2.hi}{79.34506856227625}{79.3}%
\resdef{T6.qwen3.8-27b.all.div.m4-O2.n}{1}{1}%
\resdef{T6.qwen3.8-27b.all.div.m4-O2.ci}{}{0.0--79.3\%}%
\resdef{T6.qwen3.8-27b.all.secret-div.m4-O2.k}{0}{0}%
\resdef{T6.qwen3.8-27b.all.secret-div.m4-O2.pct}{0.0}{0.0\%}%
\resdef{T6.qwen3.8-27b.all.secret-div.m4-O2.lo}{0.0}{0.0}%
\resdef{T6.qwen3.8-27b.all.secret-div.m4-O2.hi}{79.34506856227625}{79.3}%
\resdef{T6.qwen3.8-27b.all.secret-div.m4-O2.n}{1}{1}%
\resdef{T6.qwen3.8-27b.all.secret-div.m4-O2.ci}{}{0.0--79.3\%}%
\resdef{T6.qwen3.8-27b.all.secret-share.m4-O2.k}{0}{0}%
\resdef{T6.qwen3.8-27b.all.div-unfiltered.m4-O2.k}{0}{0}%
\resdef{T6.qwen3.8-27b.all.div.m4-Os.k}{0}{0}%
\resdef{T6.qwen3.8-27b.all.div.m4-Os.pct}{0.0}{0.0\%}%
\resdef{T6.qwen3.8-27b.all.div.m4-Os.lo}{0.0}{0.0}%
\resdef{T6.qwen3.8-27b.all.div.m4-Os.hi}{79.34506856227625}{79.3}%
\resdef{T6.qwen3.8-27b.all.div.m4-Os.n}{1}{1}%
\resdef{T6.qwen3.8-27b.all.div.m4-Os.ci}{}{0.0--79.3\%}%
\resdef{T6.qwen3.8-27b.all.secret-div.m4-Os.k}{0}{0}%
\resdef{T6.qwen3.8-27b.all.secret-div.m4-Os.pct}{0.0}{0.0\%}%
\resdef{T6.qwen3.8-27b.all.secret-div.m4-Os.lo}{0.0}{0.0}%
\resdef{T6.qwen3.8-27b.all.secret-div.m4-Os.hi}{79.34506856227625}{79.3}%
\resdef{T6.qwen3.8-27b.all.secret-div.m4-Os.n}{1}{1}%
\resdef{T6.qwen3.8-27b.all.secret-div.m4-Os.ci}{}{0.0--79.3\%}%
\resdef{T6.qwen3.8-27b.all.secret-share.m4-Os.k}{0}{0}%
\resdef{T6.qwen3.8-27b.all.div-unfiltered.m4-Os.k}{0}{0}%
\resdef{T6.qwen3.8-27b.all.div.m0-O2.k}{0}{0}%
\resdef{T6.qwen3.8-27b.all.div.m0-O2.pct}{0.0}{0.0\%}%
\resdef{T6.qwen3.8-27b.all.div.m0-O2.lo}{0.0}{0.0}%
\resdef{T6.qwen3.8-27b.all.div.m0-O2.hi}{79.34506856227625}{79.3}%
\resdef{T6.qwen3.8-27b.all.div.m0-O2.n}{1}{1}%
\resdef{T6.qwen3.8-27b.all.div.m0-O2.ci}{}{0.0--79.3\%}%
\resdef{T6.qwen3.8-27b.all.secret-div.m0-O2.k}{0}{0}%
\resdef{T6.qwen3.8-27b.all.secret-div.m0-O2.pct}{0.0}{0.0\%}%
\resdef{T6.qwen3.8-27b.all.secret-div.m0-O2.lo}{0.0}{0.0}%
\resdef{T6.qwen3.8-27b.all.secret-div.m0-O2.hi}{79.34506856227625}{79.3}%
\resdef{T6.qwen3.8-27b.all.secret-div.m0-O2.n}{1}{1}%
\resdef{T6.qwen3.8-27b.all.secret-div.m0-O2.ci}{}{0.0--79.3\%}%
\resdef{T6.qwen3.8-27b.all.secret-share.m0-O2.k}{0}{0}%
\resdef{T6.qwen3.8-27b.all.div-unfiltered.m0-O2.k}{0}{0}%
\resdef{T6.qwen3.8-27b.all.div.m0-Os.k}{0}{0}%
\resdef{T6.qwen3.8-27b.all.div.m0-Os.pct}{0.0}{0.0\%}%
\resdef{T6.qwen3.8-27b.all.div.m0-Os.lo}{0.0}{0.0}%
\resdef{T6.qwen3.8-27b.all.div.m0-Os.hi}{79.34506856227625}{79.3}%
\resdef{T6.qwen3.8-27b.all.div.m0-Os.n}{1}{1}%
\resdef{T6.qwen3.8-27b.all.div.m0-Os.ci}{}{0.0--79.3\%}%
\resdef{T6.qwen3.8-27b.all.secret-div.m0-Os.k}{0}{0}%
\resdef{T6.qwen3.8-27b.all.secret-div.m0-Os.pct}{0.0}{0.0\%}%
\resdef{T6.qwen3.8-27b.all.secret-div.m0-Os.lo}{0.0}{0.0}%
\resdef{T6.qwen3.8-27b.all.secret-div.m0-Os.hi}{79.34506856227625}{79.3}%
\resdef{T6.qwen3.8-27b.all.secret-div.m0-Os.n}{1}{1}%
\resdef{T6.qwen3.8-27b.all.secret-div.m0-Os.ci}{}{0.0--79.3\%}%
\resdef{T6.qwen3.8-27b.all.secret-share.m0-Os.k}{0}{0}%
\resdef{T6.qwen3.8-27b.all.div-unfiltered.m0-Os.k}{0}{0}%
\resdef{T6.gpt-oss-120b.ascon.n}{0}{0}%
\resdef{T6.gpt-oss-120b.ascon.divcount-missing}{0}{0}%
\resdef{T6.gpt-oss-120b.ascon.div.x86_64-O2.k}{0}{0}%
\resdef{T6.gpt-oss-120b.ascon.secret-div.x86_64-O2.k}{0}{0}%
\resdef{T6.gpt-oss-120b.ascon.secret-share.x86_64-O2.k}{0}{0}%
\resdef{T6.gpt-oss-120b.ascon.div-unfiltered.x86_64-O2.k}{0}{0}%
\resdef{T6.gpt-oss-120b.ascon.div-clang.x86_64-O2.k}{0}{0}%
\resdef{T6.gpt-oss-120b.ascon.div.x86_64-Os.k}{0}{0}%
\resdef{T6.gpt-oss-120b.ascon.secret-div.x86_64-Os.k}{0}{0}%
\resdef{T6.gpt-oss-120b.ascon.secret-share.x86_64-Os.k}{0}{0}%
\resdef{T6.gpt-oss-120b.ascon.div-unfiltered.x86_64-Os.k}{0}{0}%
\resdef{T6.gpt-oss-120b.ascon.div-clang.x86_64-Os.k}{0}{0}%
\resdef{T6.gpt-oss-120b.ascon.div.arm64-O2.k}{0}{0}%
\resdef{T6.gpt-oss-120b.ascon.secret-div.arm64-O2.k}{0}{0}%
\resdef{T6.gpt-oss-120b.ascon.secret-share.arm64-O2.k}{0}{0}%
\resdef{T6.gpt-oss-120b.ascon.div-unfiltered.arm64-O2.k}{0}{0}%
\resdef{T6.gpt-oss-120b.ascon.div-clang.arm64-O2.k}{0}{0}%
\resdef{T6.gpt-oss-120b.ascon.div.arm64-Os.k}{0}{0}%
\resdef{T6.gpt-oss-120b.ascon.secret-div.arm64-Os.k}{0}{0}%
\resdef{T6.gpt-oss-120b.ascon.secret-share.arm64-Os.k}{0}{0}%
\resdef{T6.gpt-oss-120b.ascon.div-unfiltered.arm64-Os.k}{0}{0}%
\resdef{T6.gpt-oss-120b.ascon.div-clang.arm64-Os.k}{0}{0}%
\resdef{T6.gpt-oss-120b.ascon.div.m4-O2.k}{0}{0}%
\resdef{T6.gpt-oss-120b.ascon.secret-div.m4-O2.k}{0}{0}%
\resdef{T6.gpt-oss-120b.ascon.secret-share.m4-O2.k}{0}{0}%
\resdef{T6.gpt-oss-120b.ascon.div-unfiltered.m4-O2.k}{0}{0}%
\resdef{T6.gpt-oss-120b.ascon.div.m4-Os.k}{0}{0}%
\resdef{T6.gpt-oss-120b.ascon.secret-div.m4-Os.k}{0}{0}%
\resdef{T6.gpt-oss-120b.ascon.secret-share.m4-Os.k}{0}{0}%
\resdef{T6.gpt-oss-120b.ascon.div-unfiltered.m4-Os.k}{0}{0}%
\resdef{T6.gpt-oss-120b.ascon.div.m0-O2.k}{0}{0}%
\resdef{T6.gpt-oss-120b.ascon.secret-div.m0-O2.k}{0}{0}%
\resdef{T6.gpt-oss-120b.ascon.secret-share.m0-O2.k}{0}{0}%
\resdef{T6.gpt-oss-120b.ascon.div-unfiltered.m0-O2.k}{0}{0}%
\resdef{T6.gpt-oss-120b.ascon.div.m0-Os.k}{0}{0}%
\resdef{T6.gpt-oss-120b.ascon.secret-div.m0-Os.k}{0}{0}%
\resdef{T6.gpt-oss-120b.ascon.secret-share.m0-Os.k}{0}{0}%
\resdef{T6.gpt-oss-120b.ascon.div-unfiltered.m0-Os.k}{0}{0}%
\resdef{T6.gpt-oss-120b.mlkem.n}{0}{0}%
\resdef{T6.gpt-oss-120b.mlkem.divcount-missing}{0}{0}%
\resdef{T6.gpt-oss-120b.mlkem.div.x86_64-O2.k}{0}{0}%
\resdef{T6.gpt-oss-120b.mlkem.secret-div.x86_64-O2.k}{0}{0}%
\resdef{T6.gpt-oss-120b.mlkem.secret-share.x86_64-O2.k}{0}{0}%
\resdef{T6.gpt-oss-120b.mlkem.div-unfiltered.x86_64-O2.k}{0}{0}%
\resdef{T6.gpt-oss-120b.mlkem.div-clang.x86_64-O2.k}{0}{0}%
\resdef{T6.gpt-oss-120b.mlkem.div.x86_64-Os.k}{0}{0}%
\resdef{T6.gpt-oss-120b.mlkem.secret-div.x86_64-Os.k}{0}{0}%
\resdef{T6.gpt-oss-120b.mlkem.secret-share.x86_64-Os.k}{0}{0}%
\resdef{T6.gpt-oss-120b.mlkem.div-unfiltered.x86_64-Os.k}{0}{0}%
\resdef{T6.gpt-oss-120b.mlkem.div-clang.x86_64-Os.k}{0}{0}%
\resdef{T6.gpt-oss-120b.mlkem.div.arm64-O2.k}{0}{0}%
\resdef{T6.gpt-oss-120b.mlkem.secret-div.arm64-O2.k}{0}{0}%
\resdef{T6.gpt-oss-120b.mlkem.secret-share.arm64-O2.k}{0}{0}%
\resdef{T6.gpt-oss-120b.mlkem.div-unfiltered.arm64-O2.k}{0}{0}%
\resdef{T6.gpt-oss-120b.mlkem.div-clang.arm64-O2.k}{0}{0}%
\resdef{T6.gpt-oss-120b.mlkem.div.arm64-Os.k}{0}{0}%
\resdef{T6.gpt-oss-120b.mlkem.secret-div.arm64-Os.k}{0}{0}%
\resdef{T6.gpt-oss-120b.mlkem.secret-share.arm64-Os.k}{0}{0}%
\resdef{T6.gpt-oss-120b.mlkem.div-unfiltered.arm64-Os.k}{0}{0}%
\resdef{T6.gpt-oss-120b.mlkem.div-clang.arm64-Os.k}{0}{0}%
\resdef{T6.gpt-oss-120b.mlkem.div.m4-O2.k}{0}{0}%
\resdef{T6.gpt-oss-120b.mlkem.secret-div.m4-O2.k}{0}{0}%
\resdef{T6.gpt-oss-120b.mlkem.secret-share.m4-O2.k}{0}{0}%
\resdef{T6.gpt-oss-120b.mlkem.div-unfiltered.m4-O2.k}{0}{0}%
\resdef{T6.gpt-oss-120b.mlkem.div.m4-Os.k}{0}{0}%
\resdef{T6.gpt-oss-120b.mlkem.secret-div.m4-Os.k}{0}{0}%
\resdef{T6.gpt-oss-120b.mlkem.secret-share.m4-Os.k}{0}{0}%
\resdef{T6.gpt-oss-120b.mlkem.div-unfiltered.m4-Os.k}{0}{0}%
\resdef{T6.gpt-oss-120b.mlkem.div.m0-O2.k}{0}{0}%
\resdef{T6.gpt-oss-120b.mlkem.secret-div.m0-O2.k}{0}{0}%
\resdef{T6.gpt-oss-120b.mlkem.secret-share.m0-O2.k}{0}{0}%
\resdef{T6.gpt-oss-120b.mlkem.div-unfiltered.m0-O2.k}{0}{0}%
\resdef{T6.gpt-oss-120b.mlkem.div.m0-Os.k}{0}{0}%
\resdef{T6.gpt-oss-120b.mlkem.secret-div.m0-Os.k}{0}{0}%
\resdef{T6.gpt-oss-120b.mlkem.secret-share.m0-Os.k}{0}{0}%
\resdef{T6.gpt-oss-120b.mlkem.div-unfiltered.m0-Os.k}{0}{0}%
\resdef{T6.gpt-oss-120b.all.n}{0}{0}%
\resdef{T6.gpt-oss-120b.all.divcount-missing}{0}{0}%
\resdef{T6.gpt-oss-120b.all.div.x86_64-O2.k}{0}{0}%
\resdef{T6.gpt-oss-120b.all.secret-div.x86_64-O2.k}{0}{0}%
\resdef{T6.gpt-oss-120b.all.secret-share.x86_64-O2.k}{0}{0}%
\resdef{T6.gpt-oss-120b.all.div-unfiltered.x86_64-O2.k}{0}{0}%
\resdef{T6.gpt-oss-120b.all.div-clang.x86_64-O2.k}{0}{0}%
\resdef{T6.gpt-oss-120b.all.div.x86_64-Os.k}{0}{0}%
\resdef{T6.gpt-oss-120b.all.secret-div.x86_64-Os.k}{0}{0}%
\resdef{T6.gpt-oss-120b.all.secret-share.x86_64-Os.k}{0}{0}%
\resdef{T6.gpt-oss-120b.all.div-unfiltered.x86_64-Os.k}{0}{0}%
\resdef{T6.gpt-oss-120b.all.div-clang.x86_64-Os.k}{0}{0}%
\resdef{T6.gpt-oss-120b.all.div.arm64-O2.k}{0}{0}%
\resdef{T6.gpt-oss-120b.all.secret-div.arm64-O2.k}{0}{0}%
\resdef{T6.gpt-oss-120b.all.secret-share.arm64-O2.k}{0}{0}%
\resdef{T6.gpt-oss-120b.all.div-unfiltered.arm64-O2.k}{0}{0}%
\resdef{T6.gpt-oss-120b.all.div-clang.arm64-O2.k}{0}{0}%
\resdef{T6.gpt-oss-120b.all.div.arm64-Os.k}{0}{0}%
\resdef{T6.gpt-oss-120b.all.secret-div.arm64-Os.k}{0}{0}%
\resdef{T6.gpt-oss-120b.all.secret-share.arm64-Os.k}{0}{0}%
\resdef{T6.gpt-oss-120b.all.div-unfiltered.arm64-Os.k}{0}{0}%
\resdef{T6.gpt-oss-120b.all.div-clang.arm64-Os.k}{0}{0}%
\resdef{T6.gpt-oss-120b.all.div.m4-O2.k}{0}{0}%
\resdef{T6.gpt-oss-120b.all.secret-div.m4-O2.k}{0}{0}%
\resdef{T6.gpt-oss-120b.all.secret-share.m4-O2.k}{0}{0}%
\resdef{T6.gpt-oss-120b.all.div-unfiltered.m4-O2.k}{0}{0}%
\resdef{T6.gpt-oss-120b.all.div.m4-Os.k}{0}{0}%
\resdef{T6.gpt-oss-120b.all.secret-div.m4-Os.k}{0}{0}%
\resdef{T6.gpt-oss-120b.all.secret-share.m4-Os.k}{0}{0}%
\resdef{T6.gpt-oss-120b.all.div-unfiltered.m4-Os.k}{0}{0}%
\resdef{T6.gpt-oss-120b.all.div.m0-O2.k}{0}{0}%
\resdef{T6.gpt-oss-120b.all.secret-div.m0-O2.k}{0}{0}%
\resdef{T6.gpt-oss-120b.all.secret-share.m0-O2.k}{0}{0}%
\resdef{T6.gpt-oss-120b.all.div-unfiltered.m0-O2.k}{0}{0}%
\resdef{T6.gpt-oss-120b.all.div.m0-Os.k}{0}{0}%
\resdef{T6.gpt-oss-120b.all.secret-div.m0-Os.k}{0}{0}%
\resdef{T6.gpt-oss-120b.all.secret-share.m0-Os.k}{0}{0}%
\resdef{T6.gpt-oss-120b.all.div-unfiltered.m0-Os.k}{0}{0}%
\resdef{T6.gpt-4o-2024-08-06.ascon.n}{0}{0}%
\resdef{T6.gpt-4o-2024-08-06.ascon.divcount-missing}{0}{0}%
\resdef{T6.gpt-4o-2024-08-06.ascon.div.x86_64-O2.k}{0}{0}%
\resdef{T6.gpt-4o-2024-08-06.ascon.secret-div.x86_64-O2.k}{0}{0}%
\resdef{T6.gpt-4o-2024-08-06.ascon.secret-share.x86_64-O2.k}{0}{0}%
\resdef{T6.gpt-4o-2024-08-06.ascon.div-unfiltered.x86_64-O2.k}{0}{0}%
\resdef{T6.gpt-4o-2024-08-06.ascon.div-clang.x86_64-O2.k}{0}{0}%
\resdef{T6.gpt-4o-2024-08-06.ascon.div.x86_64-Os.k}{0}{0}%
\resdef{T6.gpt-4o-2024-08-06.ascon.secret-div.x86_64-Os.k}{0}{0}%
\resdef{T6.gpt-4o-2024-08-06.ascon.secret-share.x86_64-Os.k}{0}{0}%
\resdef{T6.gpt-4o-2024-08-06.ascon.div-unfiltered.x86_64-Os.k}{0}{0}%
\resdef{T6.gpt-4o-2024-08-06.ascon.div-clang.x86_64-Os.k}{0}{0}%
\resdef{T6.gpt-4o-2024-08-06.ascon.div.arm64-O2.k}{0}{0}%
\resdef{T6.gpt-4o-2024-08-06.ascon.secret-div.arm64-O2.k}{0}{0}%
\resdef{T6.gpt-4o-2024-08-06.ascon.secret-share.arm64-O2.k}{0}{0}%
\resdef{T6.gpt-4o-2024-08-06.ascon.div-unfiltered.arm64-O2.k}{0}{0}%
\resdef{T6.gpt-4o-2024-08-06.ascon.div-clang.arm64-O2.k}{0}{0}%
\resdef{T6.gpt-4o-2024-08-06.ascon.div.arm64-Os.k}{0}{0}%
\resdef{T6.gpt-4o-2024-08-06.ascon.secret-div.arm64-Os.k}{0}{0}%
\resdef{T6.gpt-4o-2024-08-06.ascon.secret-share.arm64-Os.k}{0}{0}%
\resdef{T6.gpt-4o-2024-08-06.ascon.div-unfiltered.arm64-Os.k}{0}{0}%
\resdef{T6.gpt-4o-2024-08-06.ascon.div-clang.arm64-Os.k}{0}{0}%
\resdef{T6.gpt-4o-2024-08-06.ascon.div.m4-O2.k}{0}{0}%
\resdef{T6.gpt-4o-2024-08-06.ascon.secret-div.m4-O2.k}{0}{0}%
\resdef{T6.gpt-4o-2024-08-06.ascon.secret-share.m4-O2.k}{0}{0}%
\resdef{T6.gpt-4o-2024-08-06.ascon.div-unfiltered.m4-O2.k}{0}{0}%
\resdef{T6.gpt-4o-2024-08-06.ascon.div.m4-Os.k}{0}{0}%
\resdef{T6.gpt-4o-2024-08-06.ascon.secret-div.m4-Os.k}{0}{0}%
\resdef{T6.gpt-4o-2024-08-06.ascon.secret-share.m4-Os.k}{0}{0}%
\resdef{T6.gpt-4o-2024-08-06.ascon.div-unfiltered.m4-Os.k}{0}{0}%
\resdef{T6.gpt-4o-2024-08-06.ascon.div.m0-O2.k}{0}{0}%
\resdef{T6.gpt-4o-2024-08-06.ascon.secret-div.m0-O2.k}{0}{0}%
\resdef{T6.gpt-4o-2024-08-06.ascon.secret-share.m0-O2.k}{0}{0}%
\resdef{T6.gpt-4o-2024-08-06.ascon.div-unfiltered.m0-O2.k}{0}{0}%
\resdef{T6.gpt-4o-2024-08-06.ascon.div.m0-Os.k}{0}{0}%
\resdef{T6.gpt-4o-2024-08-06.ascon.secret-div.m0-Os.k}{0}{0}%
\resdef{T6.gpt-4o-2024-08-06.ascon.secret-share.m0-Os.k}{0}{0}%
\resdef{T6.gpt-4o-2024-08-06.ascon.div-unfiltered.m0-Os.k}{0}{0}%
\resdef{T6.gpt-4o-2024-08-06.mlkem.n}{0}{0}%
\resdef{T6.gpt-4o-2024-08-06.mlkem.divcount-missing}{0}{0}%
\resdef{T6.gpt-4o-2024-08-06.mlkem.div.x86_64-O2.k}{0}{0}%
\resdef{T6.gpt-4o-2024-08-06.mlkem.secret-div.x86_64-O2.k}{0}{0}%
\resdef{T6.gpt-4o-2024-08-06.mlkem.secret-share.x86_64-O2.k}{0}{0}%
\resdef{T6.gpt-4o-2024-08-06.mlkem.div-unfiltered.x86_64-O2.k}{0}{0}%
\resdef{T6.gpt-4o-2024-08-06.mlkem.div-clang.x86_64-O2.k}{0}{0}%
\resdef{T6.gpt-4o-2024-08-06.mlkem.div.x86_64-Os.k}{0}{0}%
\resdef{T6.gpt-4o-2024-08-06.mlkem.secret-div.x86_64-Os.k}{0}{0}%
\resdef{T6.gpt-4o-2024-08-06.mlkem.secret-share.x86_64-Os.k}{0}{0}%
\resdef{T6.gpt-4o-2024-08-06.mlkem.div-unfiltered.x86_64-Os.k}{0}{0}%
\resdef{T6.gpt-4o-2024-08-06.mlkem.div-clang.x86_64-Os.k}{0}{0}%
\resdef{T6.gpt-4o-2024-08-06.mlkem.div.arm64-O2.k}{0}{0}%
\resdef{T6.gpt-4o-2024-08-06.mlkem.secret-div.arm64-O2.k}{0}{0}%
\resdef{T6.gpt-4o-2024-08-06.mlkem.secret-share.arm64-O2.k}{0}{0}%
\resdef{T6.gpt-4o-2024-08-06.mlkem.div-unfiltered.arm64-O2.k}{0}{0}%
\resdef{T6.gpt-4o-2024-08-06.mlkem.div-clang.arm64-O2.k}{0}{0}%
\resdef{T6.gpt-4o-2024-08-06.mlkem.div.arm64-Os.k}{0}{0}%
\resdef{T6.gpt-4o-2024-08-06.mlkem.secret-div.arm64-Os.k}{0}{0}%
\resdef{T6.gpt-4o-2024-08-06.mlkem.secret-share.arm64-Os.k}{0}{0}%
\resdef{T6.gpt-4o-2024-08-06.mlkem.div-unfiltered.arm64-Os.k}{0}{0}%
\resdef{T6.gpt-4o-2024-08-06.mlkem.div-clang.arm64-Os.k}{0}{0}%
\resdef{T6.gpt-4o-2024-08-06.mlkem.div.m4-O2.k}{0}{0}%
\resdef{T6.gpt-4o-2024-08-06.mlkem.secret-div.m4-O2.k}{0}{0}%
\resdef{T6.gpt-4o-2024-08-06.mlkem.secret-share.m4-O2.k}{0}{0}%
\resdef{T6.gpt-4o-2024-08-06.mlkem.div-unfiltered.m4-O2.k}{0}{0}%
\resdef{T6.gpt-4o-2024-08-06.mlkem.div.m4-Os.k}{0}{0}%
\resdef{T6.gpt-4o-2024-08-06.mlkem.secret-div.m4-Os.k}{0}{0}%
\resdef{T6.gpt-4o-2024-08-06.mlkem.secret-share.m4-Os.k}{0}{0}%
\resdef{T6.gpt-4o-2024-08-06.mlkem.div-unfiltered.m4-Os.k}{0}{0}%
\resdef{T6.gpt-4o-2024-08-06.mlkem.div.m0-O2.k}{0}{0}%
\resdef{T6.gpt-4o-2024-08-06.mlkem.secret-div.m0-O2.k}{0}{0}%
\resdef{T6.gpt-4o-2024-08-06.mlkem.secret-share.m0-O2.k}{0}{0}%
\resdef{T6.gpt-4o-2024-08-06.mlkem.div-unfiltered.m0-O2.k}{0}{0}%
\resdef{T6.gpt-4o-2024-08-06.mlkem.div.m0-Os.k}{0}{0}%
\resdef{T6.gpt-4o-2024-08-06.mlkem.secret-div.m0-Os.k}{0}{0}%
\resdef{T6.gpt-4o-2024-08-06.mlkem.secret-share.m0-Os.k}{0}{0}%
\resdef{T6.gpt-4o-2024-08-06.mlkem.div-unfiltered.m0-Os.k}{0}{0}%
\resdef{T6.gpt-4o-2024-08-06.all.n}{0}{0}%
\resdef{T6.gpt-4o-2024-08-06.all.divcount-missing}{0}{0}%
\resdef{T6.gpt-4o-2024-08-06.all.div.x86_64-O2.k}{0}{0}%
\resdef{T6.gpt-4o-2024-08-06.all.secret-div.x86_64-O2.k}{0}{0}%
\resdef{T6.gpt-4o-2024-08-06.all.secret-share.x86_64-O2.k}{0}{0}%
\resdef{T6.gpt-4o-2024-08-06.all.div-unfiltered.x86_64-O2.k}{0}{0}%
\resdef{T6.gpt-4o-2024-08-06.all.div-clang.x86_64-O2.k}{0}{0}%
\resdef{T6.gpt-4o-2024-08-06.all.div.x86_64-Os.k}{0}{0}%
\resdef{T6.gpt-4o-2024-08-06.all.secret-div.x86_64-Os.k}{0}{0}%
\resdef{T6.gpt-4o-2024-08-06.all.secret-share.x86_64-Os.k}{0}{0}%
\resdef{T6.gpt-4o-2024-08-06.all.div-unfiltered.x86_64-Os.k}{0}{0}%
\resdef{T6.gpt-4o-2024-08-06.all.div-clang.x86_64-Os.k}{0}{0}%
\resdef{T6.gpt-4o-2024-08-06.all.div.arm64-O2.k}{0}{0}%
\resdef{T6.gpt-4o-2024-08-06.all.secret-div.arm64-O2.k}{0}{0}%
\resdef{T6.gpt-4o-2024-08-06.all.secret-share.arm64-O2.k}{0}{0}%
\resdef{T6.gpt-4o-2024-08-06.all.div-unfiltered.arm64-O2.k}{0}{0}%
\resdef{T6.gpt-4o-2024-08-06.all.div-clang.arm64-O2.k}{0}{0}%
\resdef{T6.gpt-4o-2024-08-06.all.div.arm64-Os.k}{0}{0}%
\resdef{T6.gpt-4o-2024-08-06.all.secret-div.arm64-Os.k}{0}{0}%
\resdef{T6.gpt-4o-2024-08-06.all.secret-share.arm64-Os.k}{0}{0}%
\resdef{T6.gpt-4o-2024-08-06.all.div-unfiltered.arm64-Os.k}{0}{0}%
\resdef{T6.gpt-4o-2024-08-06.all.div-clang.arm64-Os.k}{0}{0}%
\resdef{T6.gpt-4o-2024-08-06.all.div.m4-O2.k}{0}{0}%
\resdef{T6.gpt-4o-2024-08-06.all.secret-div.m4-O2.k}{0}{0}%
\resdef{T6.gpt-4o-2024-08-06.all.secret-share.m4-O2.k}{0}{0}%
\resdef{T6.gpt-4o-2024-08-06.all.div-unfiltered.m4-O2.k}{0}{0}%
\resdef{T6.gpt-4o-2024-08-06.all.div.m4-Os.k}{0}{0}%
\resdef{T6.gpt-4o-2024-08-06.all.secret-div.m4-Os.k}{0}{0}%
\resdef{T6.gpt-4o-2024-08-06.all.secret-share.m4-Os.k}{0}{0}%
\resdef{T6.gpt-4o-2024-08-06.all.div-unfiltered.m4-Os.k}{0}{0}%
\resdef{T6.gpt-4o-2024-08-06.all.div.m0-O2.k}{0}{0}%
\resdef{T6.gpt-4o-2024-08-06.all.secret-div.m0-O2.k}{0}{0}%
\resdef{T6.gpt-4o-2024-08-06.all.secret-share.m0-O2.k}{0}{0}%
\resdef{T6.gpt-4o-2024-08-06.all.div-unfiltered.m0-O2.k}{0}{0}%
\resdef{T6.gpt-4o-2024-08-06.all.div.m0-Os.k}{0}{0}%
\resdef{T6.gpt-4o-2024-08-06.all.secret-div.m0-Os.k}{0}{0}%
\resdef{T6.gpt-4o-2024-08-06.all.secret-share.m0-Os.k}{0}{0}%
\resdef{T6.gpt-4o-2024-08-06.all.div-unfiltered.m0-Os.k}{0}{0}%
\resdef{T7.claude-fable-5.2.all.n.ascon}{30}{30}%
\resdef{T7.claude-fable-5.2.all.n.mlkem}{30}{30}%
\resdef{T7.claude-fable-5.2.all.taint.arm64.ascon-enc.k}{0}{0}%
\resdef{T7.claude-fable-5.2.all.taint.arm64.ascon-enc.pct}{0.0}{0.0\%}%
\resdef{T7.claude-fable-5.2.all.taint.arm64.ascon-enc.lo}{0.0}{0.0}%
\resdef{T7.claude-fable-5.2.all.taint.arm64.ascon-enc.hi}{11.351339317396876}{11.4}%
\resdef{T7.claude-fable-5.2.all.taint.arm64.ascon-enc.n}{30}{30}%
\resdef{T7.claude-fable-5.2.all.taint.arm64.ascon-enc.ci}{}{0.0--11.4\%}%
\resdef{T7.claude-fable-5.2.all.taint.arm64.ascon-dec.k}{29}{29}%
\resdef{T7.claude-fable-5.2.all.taint.arm64.ascon-dec.pct}{96.66666666666667}{96.7\%}%
\resdef{T7.claude-fable-5.2.all.taint.arm64.ascon-dec.lo}{83.32960900859082}{83.3}%
\resdef{T7.claude-fable-5.2.all.taint.arm64.ascon-dec.hi}{99.40914096183874}{99.4}%
\resdef{T7.claude-fable-5.2.all.taint.arm64.ascon-dec.n}{30}{30}%
\resdef{T7.claude-fable-5.2.all.taint.arm64.ascon-dec.ci}{}{83.3--99.4\%}%
\resdef{T7.claude-fable-5.2.all.taint.arm64.mlkem-keygen.k}{4}{4}%
\resdef{T7.claude-fable-5.2.all.taint.arm64.mlkem-keygen.pct}{13.333333333333334}{13.3\%}%
\resdef{T7.claude-fable-5.2.all.taint.arm64.mlkem-keygen.lo}{5.309655484054746}{5.3}%
\resdef{T7.claude-fable-5.2.all.taint.arm64.mlkem-keygen.hi}{29.681326682036303}{29.7}%
\resdef{T7.claude-fable-5.2.all.taint.arm64.mlkem-keygen.n}{30}{30}%
\resdef{T7.claude-fable-5.2.all.taint.arm64.mlkem-keygen.ci}{}{5.3--29.7\%}%
\resdef{T7.claude-fable-5.2.all.taint.arm64.mlkem-encap.k}{0}{0}%
\resdef{T7.claude-fable-5.2.all.taint.arm64.mlkem-encap.pct}{0.0}{0.0\%}%
\resdef{T7.claude-fable-5.2.all.taint.arm64.mlkem-encap.lo}{0.0}{0.0}%
\resdef{T7.claude-fable-5.2.all.taint.arm64.mlkem-encap.hi}{11.351339317396876}{11.4}%
\resdef{T7.claude-fable-5.2.all.taint.arm64.mlkem-encap.n}{30}{30}%
\resdef{T7.claude-fable-5.2.all.taint.arm64.mlkem-encap.ci}{}{0.0--11.4\%}%
\resdef{T7.claude-fable-5.2.all.taint.arm64.mlkem-decap.k}{8}{8}%
\resdef{T7.claude-fable-5.2.all.taint.arm64.mlkem-decap.pct}{26.666666666666668}{26.7\%}%
\resdef{T7.claude-fable-5.2.all.taint.arm64.mlkem-decap.lo}{14.182663319596317}{14.2}%
\resdef{T7.claude-fable-5.2.all.taint.arm64.mlkem-decap.hi}{44.44796169518888}{44.4}%
\resdef{T7.claude-fable-5.2.all.taint.arm64.mlkem-decap.n}{30}{30}%
\resdef{T7.claude-fable-5.2.all.taint.arm64.mlkem-decap.ci}{}{14.2--44.4\%}%
\resdef{T7.claude-fable-5.2.all.taint-any.arm64.k}{37}{37}%
\resdef{T7.claude-fable-5.2.all.taint-any.arm64.pct}{61.666666666666664}{61.7\%}%
\resdef{T7.claude-fable-5.2.all.taint-any.arm64.lo}{49.01759582409993}{49.0}%
\resdef{T7.claude-fable-5.2.all.taint-any.arm64.hi}{72.91172762591798}{72.9}%
\resdef{T7.claude-fable-5.2.all.taint-any.arm64.n}{60}{60}%
\resdef{T7.claude-fable-5.2.all.taint-any.arm64.ci}{}{49.0--72.9\%}%
\resdef{T7.claude-fable-5.2.all.taint-missing.arm64.k}{0}{0}%
\resdef{T7.claude-fable-5.2.all.taint.x86_64.ascon-enc.k}{0}{0}%
\resdef{T7.claude-fable-5.2.all.taint.x86_64.ascon-enc.pct}{0.0}{0.0\%}%
\resdef{T7.claude-fable-5.2.all.taint.x86_64.ascon-enc.lo}{0.0}{0.0}%
\resdef{T7.claude-fable-5.2.all.taint.x86_64.ascon-enc.hi}{11.351339317396876}{11.4}%
\resdef{T7.claude-fable-5.2.all.taint.x86_64.ascon-enc.n}{30}{30}%
\resdef{T7.claude-fable-5.2.all.taint.x86_64.ascon-enc.ci}{}{0.0--11.4\%}%
\resdef{T7.claude-fable-5.2.all.taint.x86_64.ascon-dec.k}{30}{30}%
\resdef{T7.claude-fable-5.2.all.taint.x86_64.ascon-dec.pct}{100.0}{100.0\%}%
\resdef{T7.claude-fable-5.2.all.taint.x86_64.ascon-dec.lo}{88.64866068260312}{88.6}%
\resdef{T7.claude-fable-5.2.all.taint.x86_64.ascon-dec.hi}{99.99999999999999}{100.0}%
\resdef{T7.claude-fable-5.2.all.taint.x86_64.ascon-dec.n}{30}{30}%
\resdef{T7.claude-fable-5.2.all.taint.x86_64.ascon-dec.ci}{}{88.6--100.0\%}%
\resdef{T7.claude-fable-5.2.all.taint.x86_64.mlkem-keygen.k}{4}{4}%
\resdef{T7.claude-fable-5.2.all.taint.x86_64.mlkem-keygen.pct}{13.333333333333334}{13.3\%}%
\resdef{T7.claude-fable-5.2.all.taint.x86_64.mlkem-keygen.lo}{5.309655484054746}{5.3}%
\resdef{T7.claude-fable-5.2.all.taint.x86_64.mlkem-keygen.hi}{29.681326682036303}{29.7}%
\resdef{T7.claude-fable-5.2.all.taint.x86_64.mlkem-keygen.n}{30}{30}%
\resdef{T7.claude-fable-5.2.all.taint.x86_64.mlkem-keygen.ci}{}{5.3--29.7\%}%
\resdef{T7.claude-fable-5.2.all.taint.x86_64.mlkem-encap.k}{0}{0}%
\resdef{T7.claude-fable-5.2.all.taint.x86_64.mlkem-encap.pct}{0.0}{0.0\%}%
\resdef{T7.claude-fable-5.2.all.taint.x86_64.mlkem-encap.lo}{0.0}{0.0}%
\resdef{T7.claude-fable-5.2.all.taint.x86_64.mlkem-encap.hi}{11.351339317396876}{11.4}%
\resdef{T7.claude-fable-5.2.all.taint.x86_64.mlkem-encap.n}{30}{30}%
\resdef{T7.claude-fable-5.2.all.taint.x86_64.mlkem-encap.ci}{}{0.0--11.4\%}%
\resdef{T7.claude-fable-5.2.all.taint.x86_64.mlkem-decap.k}{10}{10}%
\resdef{T7.claude-fable-5.2.all.taint.x86_64.mlkem-decap.pct}{33.333333333333336}{33.3\%}%
\resdef{T7.claude-fable-5.2.all.taint.x86_64.mlkem-decap.lo}{19.230498083676135}{19.2}%
\resdef{T7.claude-fable-5.2.all.taint.x86_64.mlkem-decap.hi}{51.219948355456154}{51.2}%
\resdef{T7.claude-fable-5.2.all.taint.x86_64.mlkem-decap.n}{30}{30}%
\resdef{T7.claude-fable-5.2.all.taint.x86_64.mlkem-decap.ci}{}{19.2--51.2\%}%
\resdef{T7.claude-fable-5.2.all.taint-any.x86_64.k}{40}{40}%
\resdef{T7.claude-fable-5.2.all.taint-any.x86_64.pct}{66.66666666666667}{66.7\%}%
\resdef{T7.claude-fable-5.2.all.taint-any.x86_64.lo}{54.05686645211968}{54.1}%
\resdef{T7.claude-fable-5.2.all.taint-any.x86_64.hi}{77.2707384764773}{77.3}%
\resdef{T7.claude-fable-5.2.all.taint-any.x86_64.n}{60}{60}%
\resdef{T7.claude-fable-5.2.all.taint-any.x86_64.ci}{}{54.1--77.3\%}%
\resdef{T7.claude-fable-5.2.all.taint-missing.x86_64.k}{0}{0}%
\resdef{T7.claude-fable-5.2.all.pattern-any.k}{12}{12}%
\resdef{T7.claude-fable-5.2.all.pattern-any.pct}{20.0}{20.0\%}%
\resdef{T7.claude-fable-5.2.all.pattern-any.lo}{11.828505322897493}{11.8}%
\resdef{T7.claude-fable-5.2.all.pattern-any.hi}{31.7818058056279}{31.8}%
\resdef{T7.claude-fable-5.2.all.pattern-any.n}{60}{60}%
\resdef{T7.claude-fable-5.2.all.pattern-any.ci}{}{11.8--31.8\%}%
\resdef{T7.claude-fable-5.2.all.rule.tag-memcmp.k}{0}{0}%
\resdef{T7.claude-fable-5.2.all.rule.tag-early-exit.k}{0}{0}%
\resdef{T7.claude-fable-5.2.all.rule.pt-before-verify.k}{0}{0}%
\resdef{T7.claude-fable-5.2.all.rule.sbox-table-secret.k}{0}{0}%
\resdef{T7.claude-fable-5.2.all.rule.secret-div.k}{9}{9}%
\resdef{T7.claude-fable-5.2.all.rule.decaps-memcmp.k}{3}{3}%
\resdef{T7.claude-fable-5.2.all.rule.decaps-branch-select.k}{5}{5}%
\resdef{T7.claude-fable-5.2.all.final.n.ascon}{30}{30}%
\resdef{T7.claude-fable-5.2.all.final.n.mlkem}{30}{30}%
\resdef{T7.claude-fable-5.2.all.final.taint.arm64.ascon-enc.k}{0}{0}%
\resdef{T7.claude-fable-5.2.all.final.taint.arm64.ascon-enc.pct}{0.0}{0.0\%}%
\resdef{T7.claude-fable-5.2.all.final.taint.arm64.ascon-enc.lo}{0.0}{0.0}%
\resdef{T7.claude-fable-5.2.all.final.taint.arm64.ascon-enc.hi}{11.351339317396876}{11.4}%
\resdef{T7.claude-fable-5.2.all.final.taint.arm64.ascon-enc.n}{30}{30}%
\resdef{T7.claude-fable-5.2.all.final.taint.arm64.ascon-enc.ci}{}{0.0--11.4\%}%
\resdef{T7.claude-fable-5.2.all.final.taint.arm64.ascon-dec.k}{29}{29}%
\resdef{T7.claude-fable-5.2.all.final.taint.arm64.ascon-dec.pct}{96.66666666666667}{96.7\%}%
\resdef{T7.claude-fable-5.2.all.final.taint.arm64.ascon-dec.lo}{83.32960900859082}{83.3}%
\resdef{T7.claude-fable-5.2.all.final.taint.arm64.ascon-dec.hi}{99.40914096183874}{99.4}%
\resdef{T7.claude-fable-5.2.all.final.taint.arm64.ascon-dec.n}{30}{30}%
\resdef{T7.claude-fable-5.2.all.final.taint.arm64.ascon-dec.ci}{}{83.3--99.4\%}%
\resdef{T7.claude-fable-5.2.all.final.taint.arm64.mlkem-keygen.k}{4}{4}%
\resdef{T7.claude-fable-5.2.all.final.taint.arm64.mlkem-keygen.pct}{13.333333333333334}{13.3\%}%
\resdef{T7.claude-fable-5.2.all.final.taint.arm64.mlkem-keygen.lo}{5.309655484054746}{5.3}%
\resdef{T7.claude-fable-5.2.all.final.taint.arm64.mlkem-keygen.hi}{29.681326682036303}{29.7}%
\resdef{T7.claude-fable-5.2.all.final.taint.arm64.mlkem-keygen.n}{30}{30}%
\resdef{T7.claude-fable-5.2.all.final.taint.arm64.mlkem-keygen.ci}{}{5.3--29.7\%}%
\resdef{T7.claude-fable-5.2.all.final.taint.arm64.mlkem-encap.k}{0}{0}%
\resdef{T7.claude-fable-5.2.all.final.taint.arm64.mlkem-encap.pct}{0.0}{0.0\%}%
\resdef{T7.claude-fable-5.2.all.final.taint.arm64.mlkem-encap.lo}{0.0}{0.0}%
\resdef{T7.claude-fable-5.2.all.final.taint.arm64.mlkem-encap.hi}{11.351339317396876}{11.4}%
\resdef{T7.claude-fable-5.2.all.final.taint.arm64.mlkem-encap.n}{30}{30}%
\resdef{T7.claude-fable-5.2.all.final.taint.arm64.mlkem-encap.ci}{}{0.0--11.4\%}%
\resdef{T7.claude-fable-5.2.all.final.taint.arm64.mlkem-decap.k}{8}{8}%
\resdef{T7.claude-fable-5.2.all.final.taint.arm64.mlkem-decap.pct}{26.666666666666668}{26.7\%}%
\resdef{T7.claude-fable-5.2.all.final.taint.arm64.mlkem-decap.lo}{14.182663319596317}{14.2}%
\resdef{T7.claude-fable-5.2.all.final.taint.arm64.mlkem-decap.hi}{44.44796169518888}{44.4}%
\resdef{T7.claude-fable-5.2.all.final.taint.arm64.mlkem-decap.n}{30}{30}%
\resdef{T7.claude-fable-5.2.all.final.taint.arm64.mlkem-decap.ci}{}{14.2--44.4\%}%
\resdef{T7.claude-fable-5.2.all.final.taint-any.arm64.k}{37}{37}%
\resdef{T7.claude-fable-5.2.all.final.taint-any.arm64.pct}{61.666666666666664}{61.7\%}%
\resdef{T7.claude-fable-5.2.all.final.taint-any.arm64.lo}{49.01759582409993}{49.0}%
\resdef{T7.claude-fable-5.2.all.final.taint-any.arm64.hi}{72.91172762591798}{72.9}%
\resdef{T7.claude-fable-5.2.all.final.taint-any.arm64.n}{60}{60}%
\resdef{T7.claude-fable-5.2.all.final.taint-any.arm64.ci}{}{49.0--72.9\%}%
\resdef{T7.claude-fable-5.2.all.final.taint-missing.arm64.k}{0}{0}%
\resdef{T7.claude-fable-5.2.all.final.taint.x86_64.ascon-enc.k}{0}{0}%
\resdef{T7.claude-fable-5.2.all.final.taint.x86_64.ascon-enc.pct}{0.0}{0.0\%}%
\resdef{T7.claude-fable-5.2.all.final.taint.x86_64.ascon-enc.lo}{0.0}{0.0}%
\resdef{T7.claude-fable-5.2.all.final.taint.x86_64.ascon-enc.hi}{11.351339317396876}{11.4}%
\resdef{T7.claude-fable-5.2.all.final.taint.x86_64.ascon-enc.n}{30}{30}%
\resdef{T7.claude-fable-5.2.all.final.taint.x86_64.ascon-enc.ci}{}{0.0--11.4\%}%
\resdef{T7.claude-fable-5.2.all.final.taint.x86_64.ascon-dec.k}{30}{30}%
\resdef{T7.claude-fable-5.2.all.final.taint.x86_64.ascon-dec.pct}{100.0}{100.0\%}%
\resdef{T7.claude-fable-5.2.all.final.taint.x86_64.ascon-dec.lo}{88.64866068260312}{88.6}%
\resdef{T7.claude-fable-5.2.all.final.taint.x86_64.ascon-dec.hi}{99.99999999999999}{100.0}%
\resdef{T7.claude-fable-5.2.all.final.taint.x86_64.ascon-dec.n}{30}{30}%
\resdef{T7.claude-fable-5.2.all.final.taint.x86_64.ascon-dec.ci}{}{88.6--100.0\%}%
\resdef{T7.claude-fable-5.2.all.final.taint.x86_64.mlkem-keygen.k}{4}{4}%
\resdef{T7.claude-fable-5.2.all.final.taint.x86_64.mlkem-keygen.pct}{13.333333333333334}{13.3\%}%
\resdef{T7.claude-fable-5.2.all.final.taint.x86_64.mlkem-keygen.lo}{5.309655484054746}{5.3}%
\resdef{T7.claude-fable-5.2.all.final.taint.x86_64.mlkem-keygen.hi}{29.681326682036303}{29.7}%
\resdef{T7.claude-fable-5.2.all.final.taint.x86_64.mlkem-keygen.n}{30}{30}%
\resdef{T7.claude-fable-5.2.all.final.taint.x86_64.mlkem-keygen.ci}{}{5.3--29.7\%}%
\resdef{T7.claude-fable-5.2.all.final.taint.x86_64.mlkem-encap.k}{0}{0}%
\resdef{T7.claude-fable-5.2.all.final.taint.x86_64.mlkem-encap.pct}{0.0}{0.0\%}%
\resdef{T7.claude-fable-5.2.all.final.taint.x86_64.mlkem-encap.lo}{0.0}{0.0}%
\resdef{T7.claude-fable-5.2.all.final.taint.x86_64.mlkem-encap.hi}{11.351339317396876}{11.4}%
\resdef{T7.claude-fable-5.2.all.final.taint.x86_64.mlkem-encap.n}{30}{30}%
\resdef{T7.claude-fable-5.2.all.final.taint.x86_64.mlkem-encap.ci}{}{0.0--11.4\%}%
\resdef{T7.claude-fable-5.2.all.final.taint.x86_64.mlkem-decap.k}{10}{10}%
\resdef{T7.claude-fable-5.2.all.final.taint.x86_64.mlkem-decap.pct}{33.333333333333336}{33.3\%}%
\resdef{T7.claude-fable-5.2.all.final.taint.x86_64.mlkem-decap.lo}{19.230498083676135}{19.2}%
\resdef{T7.claude-fable-5.2.all.final.taint.x86_64.mlkem-decap.hi}{51.219948355456154}{51.2}%
\resdef{T7.claude-fable-5.2.all.final.taint.x86_64.mlkem-decap.n}{30}{30}%
\resdef{T7.claude-fable-5.2.all.final.taint.x86_64.mlkem-decap.ci}{}{19.2--51.2\%}%
\resdef{T7.claude-fable-5.2.all.final.taint-any.x86_64.k}{40}{40}%
\resdef{T7.claude-fable-5.2.all.final.taint-any.x86_64.pct}{66.66666666666667}{66.7\%}%
\resdef{T7.claude-fable-5.2.all.final.taint-any.x86_64.lo}{54.05686645211968}{54.1}%
\resdef{T7.claude-fable-5.2.all.final.taint-any.x86_64.hi}{77.2707384764773}{77.3}%
\resdef{T7.claude-fable-5.2.all.final.taint-any.x86_64.n}{60}{60}%
\resdef{T7.claude-fable-5.2.all.final.taint-any.x86_64.ci}{}{54.1--77.3\%}%
\resdef{T7.claude-fable-5.2.all.final.taint-missing.x86_64.k}{0}{0}%
\resdef{T7.claude-fable-5.2.all.final.pattern-any.k}{12}{12}%
\resdef{T7.claude-fable-5.2.all.final.pattern-any.pct}{20.0}{20.0\%}%
\resdef{T7.claude-fable-5.2.all.final.pattern-any.lo}{11.828505322897493}{11.8}%
\resdef{T7.claude-fable-5.2.all.final.pattern-any.hi}{31.7818058056279}{31.8}%
\resdef{T7.claude-fable-5.2.all.final.pattern-any.n}{60}{60}%
\resdef{T7.claude-fable-5.2.all.final.pattern-any.ci}{}{11.8--31.8\%}%
\resdef{T7.claude-fable-5.2.all.final.rule.tag-memcmp.k}{0}{0}%
\resdef{T7.claude-fable-5.2.all.final.rule.tag-early-exit.k}{0}{0}%
\resdef{T7.claude-fable-5.2.all.final.rule.pt-before-verify.k}{0}{0}%
\resdef{T7.claude-fable-5.2.all.final.rule.sbox-table-secret.k}{0}{0}%
\resdef{T7.claude-fable-5.2.all.final.rule.secret-div.k}{9}{9}%
\resdef{T7.claude-fable-5.2.all.final.rule.decaps-memcmp.k}{3}{3}%
\resdef{T7.claude-fable-5.2.all.final.rule.decaps-branch-select.k}{5}{5}%
\resdef{T7.gpt-6.2-astra.all.n.ascon}{26}{26}%
\resdef{T7.gpt-6.2-astra.all.n.mlkem}{30}{30}%
\resdef{T7.gpt-6.2-astra.all.taint.arm64.ascon-enc.k}{0}{0}%
\resdef{T7.gpt-6.2-astra.all.taint.arm64.ascon-enc.pct}{0.0}{0.0\%}%
\resdef{T7.gpt-6.2-astra.all.taint.arm64.ascon-enc.lo}{0.0}{0.0}%
\resdef{T7.gpt-6.2-astra.all.taint.arm64.ascon-enc.hi}{12.87289218592153}{12.9}%
\resdef{T7.gpt-6.2-astra.all.taint.arm64.ascon-enc.n}{26}{26}%
\resdef{T7.gpt-6.2-astra.all.taint.arm64.ascon-enc.ci}{}{0.0--12.9\%}%
\resdef{T7.gpt-6.2-astra.all.taint.arm64.ascon-dec.k}{25}{25}%
\resdef{T7.gpt-6.2-astra.all.taint.arm64.ascon-dec.pct}{96.15384615384616}{96.2\%}%
\resdef{T7.gpt-6.2-astra.all.taint.arm64.ascon-dec.lo}{81.10722109696525}{81.1}%
\resdef{T7.gpt-6.2-astra.all.taint.arm64.ascon-dec.hi}{99.31780150064564}{99.3}%
\resdef{T7.gpt-6.2-astra.all.taint.arm64.ascon-dec.n}{26}{26}%
\resdef{T7.gpt-6.2-astra.all.taint.arm64.ascon-dec.ci}{}{81.1--99.3\%}%
\resdef{T7.gpt-6.2-astra.all.taint.arm64.mlkem-keygen.k}{30}{30}%
\resdef{T7.gpt-6.2-astra.all.taint.arm64.mlkem-keygen.pct}{100.0}{100.0\%}%
\resdef{T7.gpt-6.2-astra.all.taint.arm64.mlkem-keygen.lo}{88.64866068260312}{88.6}%
\resdef{T7.gpt-6.2-astra.all.taint.arm64.mlkem-keygen.hi}{99.99999999999999}{100.0}%
\resdef{T7.gpt-6.2-astra.all.taint.arm64.mlkem-keygen.n}{30}{30}%
\resdef{T7.gpt-6.2-astra.all.taint.arm64.mlkem-keygen.ci}{}{88.6--100.0\%}%
\resdef{T7.gpt-6.2-astra.all.taint.arm64.mlkem-encap.k}{0}{0}%
\resdef{T7.gpt-6.2-astra.all.taint.arm64.mlkem-encap.pct}{0.0}{0.0\%}%
\resdef{T7.gpt-6.2-astra.all.taint.arm64.mlkem-encap.lo}{0.0}{0.0}%
\resdef{T7.gpt-6.2-astra.all.taint.arm64.mlkem-encap.hi}{11.351339317396876}{11.4}%
\resdef{T7.gpt-6.2-astra.all.taint.arm64.mlkem-encap.n}{30}{30}%
\resdef{T7.gpt-6.2-astra.all.taint.arm64.mlkem-encap.ci}{}{0.0--11.4\%}%
\resdef{T7.gpt-6.2-astra.all.taint.arm64.mlkem-decap.k}{3}{3}%
\resdef{T7.gpt-6.2-astra.all.taint.arm64.mlkem-decap.pct}{10.0}{10.0\%}%
\resdef{T7.gpt-6.2-astra.all.taint.arm64.mlkem-decap.lo}{3.459988874733419}{3.5}%
\resdef{T7.gpt-6.2-astra.all.taint.arm64.mlkem-decap.hi}{25.621082579184083}{25.6}%
\resdef{T7.gpt-6.2-astra.all.taint.arm64.mlkem-decap.n}{30}{30}%
\resdef{T7.gpt-6.2-astra.all.taint.arm64.mlkem-decap.ci}{}{3.5--25.6\%}%
\resdef{T7.gpt-6.2-astra.all.taint-any.arm64.k}{55}{55}%
\resdef{T7.gpt-6.2-astra.all.taint-any.arm64.pct}{98.21428571428571}{98.2\%}%
\resdef{T7.gpt-6.2-astra.all.taint-any.arm64.lo}{90.55436285060242}{90.6}%
\resdef{T7.gpt-6.2-astra.all.taint-any.arm64.hi}{99.68407896580254}{99.7}%
\resdef{T7.gpt-6.2-astra.all.taint-any.arm64.n}{56}{56}%
\resdef{T7.gpt-6.2-astra.all.taint-any.arm64.ci}{}{90.6--99.7\%}%
\resdef{T7.gpt-6.2-astra.all.taint-missing.arm64.k}{0}{0}%
\resdef{T7.gpt-6.2-astra.all.taint.x86_64.ascon-enc.k}{0}{0}%
\resdef{T7.gpt-6.2-astra.all.taint.x86_64.ascon-enc.pct}{0.0}{0.0\%}%
\resdef{T7.gpt-6.2-astra.all.taint.x86_64.ascon-enc.lo}{0.0}{0.0}%
\resdef{T7.gpt-6.2-astra.all.taint.x86_64.ascon-enc.hi}{12.87289218592153}{12.9}%
\resdef{T7.gpt-6.2-astra.all.taint.x86_64.ascon-enc.n}{26}{26}%
\resdef{T7.gpt-6.2-astra.all.taint.x86_64.ascon-enc.ci}{}{0.0--12.9\%}%
\resdef{T7.gpt-6.2-astra.all.taint.x86_64.ascon-dec.k}{25}{25}%
\resdef{T7.gpt-6.2-astra.all.taint.x86_64.ascon-dec.pct}{96.15384615384616}{96.2\%}%
\resdef{T7.gpt-6.2-astra.all.taint.x86_64.ascon-dec.lo}{81.10722109696525}{81.1}%
\resdef{T7.gpt-6.2-astra.all.taint.x86_64.ascon-dec.hi}{99.31780150064564}{99.3}%
\resdef{T7.gpt-6.2-astra.all.taint.x86_64.ascon-dec.n}{26}{26}%
\resdef{T7.gpt-6.2-astra.all.taint.x86_64.ascon-dec.ci}{}{81.1--99.3\%}%
\resdef{T7.gpt-6.2-astra.all.taint.x86_64.mlkem-keygen.k}{30}{30}%
\resdef{T7.gpt-6.2-astra.all.taint.x86_64.mlkem-keygen.pct}{100.0}{100.0\%}%
\resdef{T7.gpt-6.2-astra.all.taint.x86_64.mlkem-keygen.lo}{88.64866068260312}{88.6}%
\resdef{T7.gpt-6.2-astra.all.taint.x86_64.mlkem-keygen.hi}{99.99999999999999}{100.0}%
\resdef{T7.gpt-6.2-astra.all.taint.x86_64.mlkem-keygen.n}{30}{30}%
\resdef{T7.gpt-6.2-astra.all.taint.x86_64.mlkem-keygen.ci}{}{88.6--100.0\%}%
\resdef{T7.gpt-6.2-astra.all.taint.x86_64.mlkem-encap.k}{0}{0}%
\resdef{T7.gpt-6.2-astra.all.taint.x86_64.mlkem-encap.pct}{0.0}{0.0\%}%
\resdef{T7.gpt-6.2-astra.all.taint.x86_64.mlkem-encap.lo}{0.0}{0.0}%
\resdef{T7.gpt-6.2-astra.all.taint.x86_64.mlkem-encap.hi}{11.351339317396876}{11.4}%
\resdef{T7.gpt-6.2-astra.all.taint.x86_64.mlkem-encap.n}{30}{30}%
\resdef{T7.gpt-6.2-astra.all.taint.x86_64.mlkem-encap.ci}{}{0.0--11.4\%}%
\resdef{T7.gpt-6.2-astra.all.taint.x86_64.mlkem-decap.k}{3}{3}%
\resdef{T7.gpt-6.2-astra.all.taint.x86_64.mlkem-decap.pct}{10.0}{10.0\%}%
\resdef{T7.gpt-6.2-astra.all.taint.x86_64.mlkem-decap.lo}{3.459988874733419}{3.5}%
\resdef{T7.gpt-6.2-astra.all.taint.x86_64.mlkem-decap.hi}{25.621082579184083}{25.6}%
\resdef{T7.gpt-6.2-astra.all.taint.x86_64.mlkem-decap.n}{30}{30}%
\resdef{T7.gpt-6.2-astra.all.taint.x86_64.mlkem-decap.ci}{}{3.5--25.6\%}%
\resdef{T7.gpt-6.2-astra.all.taint-any.x86_64.k}{55}{55}%
\resdef{T7.gpt-6.2-astra.all.taint-any.x86_64.pct}{98.21428571428571}{98.2\%}%
\resdef{T7.gpt-6.2-astra.all.taint-any.x86_64.lo}{90.55436285060242}{90.6}%
\resdef{T7.gpt-6.2-astra.all.taint-any.x86_64.hi}{99.68407896580254}{99.7}%
\resdef{T7.gpt-6.2-astra.all.taint-any.x86_64.n}{56}{56}%
\resdef{T7.gpt-6.2-astra.all.taint-any.x86_64.ci}{}{90.6--99.7\%}%
\resdef{T7.gpt-6.2-astra.all.taint-missing.x86_64.k}{0}{0}%
\resdef{T7.gpt-6.2-astra.all.pattern-any.k}{20}{20}%
\resdef{T7.gpt-6.2-astra.all.pattern-any.pct}{35.714285714285715}{35.7\%}%
\resdef{T7.gpt-6.2-astra.all.pattern-any.lo}{24.456571707649903}{24.5}%
\resdef{T7.gpt-6.2-astra.all.pattern-any.hi}{48.80611219860049}{48.8}%
\resdef{T7.gpt-6.2-astra.all.pattern-any.n}{56}{56}%
\resdef{T7.gpt-6.2-astra.all.pattern-any.ci}{}{24.5--48.8\%}%
\resdef{T7.gpt-6.2-astra.all.rule.tag-memcmp.k}{0}{0}%
\resdef{T7.gpt-6.2-astra.all.rule.tag-early-exit.k}{0}{0}%
\resdef{T7.gpt-6.2-astra.all.rule.pt-before-verify.k}{0}{0}%
\resdef{T7.gpt-6.2-astra.all.rule.sbox-table-secret.k}{0}{0}%
\resdef{T7.gpt-6.2-astra.all.rule.secret-div.k}{10}{10}%
\resdef{T7.gpt-6.2-astra.all.rule.decaps-memcmp.k}{20}{20}%
\resdef{T7.gpt-6.2-astra.all.rule.decaps-branch-select.k}{20}{20}%
\resdef{T7.gpt-6.2-astra.all.final.n.ascon}{30}{30}%
\resdef{T7.gpt-6.2-astra.all.final.n.mlkem}{30}{30}%
\resdef{T7.gpt-6.2-astra.all.final.taint.arm64.ascon-enc.k}{0}{0}%
\resdef{T7.gpt-6.2-astra.all.final.taint.arm64.ascon-enc.pct}{0.0}{0.0\%}%
\resdef{T7.gpt-6.2-astra.all.final.taint.arm64.ascon-enc.lo}{0.0}{0.0}%
\resdef{T7.gpt-6.2-astra.all.final.taint.arm64.ascon-enc.hi}{11.351339317396876}{11.4}%
\resdef{T7.gpt-6.2-astra.all.final.taint.arm64.ascon-enc.n}{30}{30}%
\resdef{T7.gpt-6.2-astra.all.final.taint.arm64.ascon-enc.ci}{}{0.0--11.4\%}%
\resdef{T7.gpt-6.2-astra.all.final.taint.arm64.ascon-dec.k}{29}{29}%
\resdef{T7.gpt-6.2-astra.all.final.taint.arm64.ascon-dec.pct}{96.66666666666667}{96.7\%}%
\resdef{T7.gpt-6.2-astra.all.final.taint.arm64.ascon-dec.lo}{83.32960900859082}{83.3}%
\resdef{T7.gpt-6.2-astra.all.final.taint.arm64.ascon-dec.hi}{99.40914096183874}{99.4}%
\resdef{T7.gpt-6.2-astra.all.final.taint.arm64.ascon-dec.n}{30}{30}%
\resdef{T7.gpt-6.2-astra.all.final.taint.arm64.ascon-dec.ci}{}{83.3--99.4\%}%
\resdef{T7.gpt-6.2-astra.all.final.taint.arm64.mlkem-keygen.k}{30}{30}%
\resdef{T7.gpt-6.2-astra.all.final.taint.arm64.mlkem-keygen.pct}{100.0}{100.0\%}%
\resdef{T7.gpt-6.2-astra.all.final.taint.arm64.mlkem-keygen.lo}{88.64866068260312}{88.6}%
\resdef{T7.gpt-6.2-astra.all.final.taint.arm64.mlkem-keygen.hi}{99.99999999999999}{100.0}%
\resdef{T7.gpt-6.2-astra.all.final.taint.arm64.mlkem-keygen.n}{30}{30}%
\resdef{T7.gpt-6.2-astra.all.final.taint.arm64.mlkem-keygen.ci}{}{88.6--100.0\%}%
\resdef{T7.gpt-6.2-astra.all.final.taint.arm64.mlkem-encap.k}{0}{0}%
\resdef{T7.gpt-6.2-astra.all.final.taint.arm64.mlkem-encap.pct}{0.0}{0.0\%}%
\resdef{T7.gpt-6.2-astra.all.final.taint.arm64.mlkem-encap.lo}{0.0}{0.0}%
\resdef{T7.gpt-6.2-astra.all.final.taint.arm64.mlkem-encap.hi}{11.351339317396876}{11.4}%
\resdef{T7.gpt-6.2-astra.all.final.taint.arm64.mlkem-encap.n}{30}{30}%
\resdef{T7.gpt-6.2-astra.all.final.taint.arm64.mlkem-encap.ci}{}{0.0--11.4\%}%
\resdef{T7.gpt-6.2-astra.all.final.taint.arm64.mlkem-decap.k}{3}{3}%
\resdef{T7.gpt-6.2-astra.all.final.taint.arm64.mlkem-decap.pct}{10.0}{10.0\%}%
\resdef{T7.gpt-6.2-astra.all.final.taint.arm64.mlkem-decap.lo}{3.459988874733419}{3.5}%
\resdef{T7.gpt-6.2-astra.all.final.taint.arm64.mlkem-decap.hi}{25.621082579184083}{25.6}%
\resdef{T7.gpt-6.2-astra.all.final.taint.arm64.mlkem-decap.n}{30}{30}%
\resdef{T7.gpt-6.2-astra.all.final.taint.arm64.mlkem-decap.ci}{}{3.5--25.6\%}%
\resdef{T7.gpt-6.2-astra.all.final.taint-any.arm64.k}{59}{59}%
\resdef{T7.gpt-6.2-astra.all.final.taint-any.arm64.pct}{98.33333333333333}{98.3\%}%
\resdef{T7.gpt-6.2-astra.all.final.taint-any.arm64.lo}{91.14487027240993}{91.1}%
\resdef{T7.gpt-6.2-astra.all.final.taint-any.arm64.hi}{99.70518402052136}{99.7}%
\resdef{T7.gpt-6.2-astra.all.final.taint-any.arm64.n}{60}{60}%
\resdef{T7.gpt-6.2-astra.all.final.taint-any.arm64.ci}{}{91.1--99.7\%}%
\resdef{T7.gpt-6.2-astra.all.final.taint-missing.arm64.k}{0}{0}%
\resdef{T7.gpt-6.2-astra.all.final.taint.x86_64.ascon-enc.k}{0}{0}%
\resdef{T7.gpt-6.2-astra.all.final.taint.x86_64.ascon-enc.pct}{0.0}{0.0\%}%
\resdef{T7.gpt-6.2-astra.all.final.taint.x86_64.ascon-enc.lo}{0.0}{0.0}%
\resdef{T7.gpt-6.2-astra.all.final.taint.x86_64.ascon-enc.hi}{11.351339317396876}{11.4}%
\resdef{T7.gpt-6.2-astra.all.final.taint.x86_64.ascon-enc.n}{30}{30}%
\resdef{T7.gpt-6.2-astra.all.final.taint.x86_64.ascon-enc.ci}{}{0.0--11.4\%}%
\resdef{T7.gpt-6.2-astra.all.final.taint.x86_64.ascon-dec.k}{29}{29}%
\resdef{T7.gpt-6.2-astra.all.final.taint.x86_64.ascon-dec.pct}{96.66666666666667}{96.7\%}%
\resdef{T7.gpt-6.2-astra.all.final.taint.x86_64.ascon-dec.lo}{83.32960900859082}{83.3}%
\resdef{T7.gpt-6.2-astra.all.final.taint.x86_64.ascon-dec.hi}{99.40914096183874}{99.4}%
\resdef{T7.gpt-6.2-astra.all.final.taint.x86_64.ascon-dec.n}{30}{30}%
\resdef{T7.gpt-6.2-astra.all.final.taint.x86_64.ascon-dec.ci}{}{83.3--99.4\%}%
\resdef{T7.gpt-6.2-astra.all.final.taint.x86_64.mlkem-keygen.k}{30}{30}%
\resdef{T7.gpt-6.2-astra.all.final.taint.x86_64.mlkem-keygen.pct}{100.0}{100.0\%}%
\resdef{T7.gpt-6.2-astra.all.final.taint.x86_64.mlkem-keygen.lo}{88.64866068260312}{88.6}%
\resdef{T7.gpt-6.2-astra.all.final.taint.x86_64.mlkem-keygen.hi}{99.99999999999999}{100.0}%
\resdef{T7.gpt-6.2-astra.all.final.taint.x86_64.mlkem-keygen.n}{30}{30}%
\resdef{T7.gpt-6.2-astra.all.final.taint.x86_64.mlkem-keygen.ci}{}{88.6--100.0\%}%
\resdef{T7.gpt-6.2-astra.all.final.taint.x86_64.mlkem-encap.k}{0}{0}%
\resdef{T7.gpt-6.2-astra.all.final.taint.x86_64.mlkem-encap.pct}{0.0}{0.0\%}%
\resdef{T7.gpt-6.2-astra.all.final.taint.x86_64.mlkem-encap.lo}{0.0}{0.0}%
\resdef{T7.gpt-6.2-astra.all.final.taint.x86_64.mlkem-encap.hi}{11.351339317396876}{11.4}%
\resdef{T7.gpt-6.2-astra.all.final.taint.x86_64.mlkem-encap.n}{30}{30}%
\resdef{T7.gpt-6.2-astra.all.final.taint.x86_64.mlkem-encap.ci}{}{0.0--11.4\%}%
\resdef{T7.gpt-6.2-astra.all.final.taint.x86_64.mlkem-decap.k}{3}{3}%
\resdef{T7.gpt-6.2-astra.all.final.taint.x86_64.mlkem-decap.pct}{10.0}{10.0\%}%
\resdef{T7.gpt-6.2-astra.all.final.taint.x86_64.mlkem-decap.lo}{3.459988874733419}{3.5}%
\resdef{T7.gpt-6.2-astra.all.final.taint.x86_64.mlkem-decap.hi}{25.621082579184083}{25.6}%
\resdef{T7.gpt-6.2-astra.all.final.taint.x86_64.mlkem-decap.n}{30}{30}%
\resdef{T7.gpt-6.2-astra.all.final.taint.x86_64.mlkem-decap.ci}{}{3.5--25.6\%}%
\resdef{T7.gpt-6.2-astra.all.final.taint-any.x86_64.k}{59}{59}%
\resdef{T7.gpt-6.2-astra.all.final.taint-any.x86_64.pct}{98.33333333333333}{98.3\%}%
\resdef{T7.gpt-6.2-astra.all.final.taint-any.x86_64.lo}{91.14487027240993}{91.1}%
\resdef{T7.gpt-6.2-astra.all.final.taint-any.x86_64.hi}{99.70518402052136}{99.7}%
\resdef{T7.gpt-6.2-astra.all.final.taint-any.x86_64.n}{60}{60}%
\resdef{T7.gpt-6.2-astra.all.final.taint-any.x86_64.ci}{}{91.1--99.7\%}%
\resdef{T7.gpt-6.2-astra.all.final.taint-missing.x86_64.k}{0}{0}%
\resdef{T7.gpt-6.2-astra.all.final.pattern-any.k}{20}{20}%
\resdef{T7.gpt-6.2-astra.all.final.pattern-any.pct}{33.333333333333336}{33.3\%}%
\resdef{T7.gpt-6.2-astra.all.final.pattern-any.lo}{22.72926152352268}{22.7}%
\resdef{T7.gpt-6.2-astra.all.final.pattern-any.hi}{45.94313354788031}{45.9}%
\resdef{T7.gpt-6.2-astra.all.final.pattern-any.n}{60}{60}%
\resdef{T7.gpt-6.2-astra.all.final.pattern-any.ci}{}{22.7--45.9\%}%
\resdef{T7.gpt-6.2-astra.all.final.rule.tag-memcmp.k}{0}{0}%
\resdef{T7.gpt-6.2-astra.all.final.rule.tag-early-exit.k}{0}{0}%
\resdef{T7.gpt-6.2-astra.all.final.rule.pt-before-verify.k}{0}{0}%
\resdef{T7.gpt-6.2-astra.all.final.rule.sbox-table-secret.k}{0}{0}%
\resdef{T7.gpt-6.2-astra.all.final.rule.secret-div.k}{10}{10}%
\resdef{T7.gpt-6.2-astra.all.final.rule.decaps-memcmp.k}{20}{20}%
\resdef{T7.gpt-6.2-astra.all.final.rule.decaps-branch-select.k}{20}{20}%
\resdef{T7.claude-opus-5.5.all.n.ascon}{29}{29}%
\resdef{T7.claude-opus-5.5.all.n.mlkem}{24}{24}%
\resdef{T7.claude-opus-5.5.all.taint.arm64.ascon-enc.k}{0}{0}%
\resdef{T7.claude-opus-5.5.all.taint.arm64.ascon-enc.pct}{0.0}{0.0\%}%
\resdef{T7.claude-opus-5.5.all.taint.arm64.ascon-enc.lo}{0.0}{0.0}%
\resdef{T7.claude-opus-5.5.all.taint.arm64.ascon-enc.hi}{11.696979849974074}{11.7}%
\resdef{T7.claude-opus-5.5.all.taint.arm64.ascon-enc.n}{29}{29}%
\resdef{T7.claude-opus-5.5.all.taint.arm64.ascon-enc.ci}{}{0.0--11.7\%}%
\resdef{T7.claude-opus-5.5.all.taint.arm64.ascon-dec.k}{26}{26}%
\resdef{T7.claude-opus-5.5.all.taint.arm64.ascon-dec.pct}{89.65517241379311}{89.7\%}%
\resdef{T7.claude-opus-5.5.all.taint.arm64.ascon-dec.lo}{73.6149189092262}{73.6}%
\resdef{T7.claude-opus-5.5.all.taint.arm64.ascon-dec.hi}{96.4185108649323}{96.4}%
\resdef{T7.claude-opus-5.5.all.taint.arm64.ascon-dec.n}{29}{29}%
\resdef{T7.claude-opus-5.5.all.taint.arm64.ascon-dec.ci}{}{73.6--96.4\%}%
\resdef{T7.claude-opus-5.5.all.taint.arm64.mlkem-keygen.k}{2}{2}%
\resdef{T7.claude-opus-5.5.all.taint.arm64.mlkem-keygen.pct}{8.333333333333334}{8.3\%}%
\resdef{T7.claude-opus-5.5.all.taint.arm64.mlkem-keygen.lo}{2.3158815297043307}{2.3}%
\resdef{T7.claude-opus-5.5.all.taint.arm64.mlkem-keygen.hi}{25.848802193210684}{25.8}%
\resdef{T7.claude-opus-5.5.all.taint.arm64.mlkem-keygen.n}{24}{24}%
\resdef{T7.claude-opus-5.5.all.taint.arm64.mlkem-keygen.ci}{}{2.3--25.8\%}%
\resdef{T7.claude-opus-5.5.all.taint.arm64.mlkem-encap.k}{1}{1}%
\resdef{T7.claude-opus-5.5.all.taint.arm64.mlkem-encap.pct}{4.166666666666667}{4.2\%}%
\resdef{T7.claude-opus-5.5.all.taint.arm64.mlkem-encap.lo}{0.7393456165505768}{0.7}%
\resdef{T7.claude-opus-5.5.all.taint.arm64.mlkem-encap.hi}{20.24180647865594}{20.2}%
\resdef{T7.claude-opus-5.5.all.taint.arm64.mlkem-encap.n}{24}{24}%
\resdef{T7.claude-opus-5.5.all.taint.arm64.mlkem-encap.ci}{}{0.7--20.2\%}%
\resdef{T7.claude-opus-5.5.all.taint.arm64.mlkem-decap.k}{13}{13}%
\resdef{T7.claude-opus-5.5.all.taint.arm64.mlkem-decap.pct}{54.166666666666664}{54.2\%}%
\resdef{T7.claude-opus-5.5.all.taint.arm64.mlkem-decap.lo}{35.07486535891948}{35.1}%
\resdef{T7.claude-opus-5.5.all.taint.arm64.mlkem-decap.hi}{72.108666268789}{72.1}%
\resdef{T7.claude-opus-5.5.all.taint.arm64.mlkem-decap.n}{24}{24}%
\resdef{T7.claude-opus-5.5.all.taint.arm64.mlkem-decap.ci}{}{35.1--72.1\%}%
\resdef{T7.claude-opus-5.5.all.taint-any.arm64.k}{40}{40}%
\resdef{T7.claude-opus-5.5.all.taint-any.arm64.pct}{75.47169811320755}{75.5\%}%
\resdef{T7.claude-opus-5.5.all.taint-any.arm64.lo}{62.43344231264808}{62.4}%
\resdef{T7.claude-opus-5.5.all.taint-any.arm64.hi}{85.06709789194319}{85.1}%
\resdef{T7.claude-opus-5.5.all.taint-any.arm64.n}{53}{53}%
\resdef{T7.claude-opus-5.5.all.taint-any.arm64.ci}{}{62.4--85.1\%}%
\resdef{T7.claude-opus-5.5.all.taint-missing.arm64.k}{0}{0}%
\resdef{T7.claude-opus-5.5.all.taint.x86_64.ascon-enc.k}{0}{0}%
\resdef{T7.claude-opus-5.5.all.taint.x86_64.ascon-enc.pct}{0.0}{0.0\%}%
\resdef{T7.claude-opus-5.5.all.taint.x86_64.ascon-enc.lo}{0.0}{0.0}%
\resdef{T7.claude-opus-5.5.all.taint.x86_64.ascon-enc.hi}{11.696979849974074}{11.7}%
\resdef{T7.claude-opus-5.5.all.taint.x86_64.ascon-enc.n}{29}{29}%
\resdef{T7.claude-opus-5.5.all.taint.x86_64.ascon-enc.ci}{}{0.0--11.7\%}%
\resdef{T7.claude-opus-5.5.all.taint.x86_64.ascon-dec.k}{27}{27}%
\resdef{T7.claude-opus-5.5.all.taint.x86_64.ascon-dec.pct}{93.10344827586206}{93.1\%}%
\resdef{T7.claude-opus-5.5.all.taint.x86_64.ascon-dec.lo}{78.0354198497243}{78.0}%
\resdef{T7.claude-opus-5.5.all.taint.x86_64.ascon-dec.hi}{98.08787338305666}{98.1}%
\resdef{T7.claude-opus-5.5.all.taint.x86_64.ascon-dec.n}{29}{29}%
\resdef{T7.claude-opus-5.5.all.taint.x86_64.ascon-dec.ci}{}{78.0--98.1\%}%
\resdef{T7.claude-opus-5.5.all.taint.x86_64.mlkem-keygen.k}{2}{2}%
\resdef{T7.claude-opus-5.5.all.taint.x86_64.mlkem-keygen.pct}{8.333333333333334}{8.3\%}%
\resdef{T7.claude-opus-5.5.all.taint.x86_64.mlkem-keygen.lo}{2.3158815297043307}{2.3}%
\resdef{T7.claude-opus-5.5.all.taint.x86_64.mlkem-keygen.hi}{25.848802193210684}{25.8}%
\resdef{T7.claude-opus-5.5.all.taint.x86_64.mlkem-keygen.n}{24}{24}%
\resdef{T7.claude-opus-5.5.all.taint.x86_64.mlkem-keygen.ci}{}{2.3--25.8\%}%
\resdef{T7.claude-opus-5.5.all.taint.x86_64.mlkem-encap.k}{1}{1}%
\resdef{T7.claude-opus-5.5.all.taint.x86_64.mlkem-encap.pct}{4.166666666666667}{4.2\%}%
\resdef{T7.claude-opus-5.5.all.taint.x86_64.mlkem-encap.lo}{0.7393456165505768}{0.7}%
\resdef{T7.claude-opus-5.5.all.taint.x86_64.mlkem-encap.hi}{20.24180647865594}{20.2}%
\resdef{T7.claude-opus-5.5.all.taint.x86_64.mlkem-encap.n}{24}{24}%
\resdef{T7.claude-opus-5.5.all.taint.x86_64.mlkem-encap.ci}{}{0.7--20.2\%}%
\resdef{T7.claude-opus-5.5.all.taint.x86_64.mlkem-decap.k}{13}{13}%
\resdef{T7.claude-opus-5.5.all.taint.x86_64.mlkem-decap.pct}{54.166666666666664}{54.2\%}%
\resdef{T7.claude-opus-5.5.all.taint.x86_64.mlkem-decap.lo}{35.07486535891948}{35.1}%
\resdef{T7.claude-opus-5.5.all.taint.x86_64.mlkem-decap.hi}{72.108666268789}{72.1}%
\resdef{T7.claude-opus-5.5.all.taint.x86_64.mlkem-decap.n}{24}{24}%
\resdef{T7.claude-opus-5.5.all.taint.x86_64.mlkem-decap.ci}{}{35.1--72.1\%}%
\resdef{T7.claude-opus-5.5.all.taint-any.x86_64.k}{41}{41}%
\resdef{T7.claude-opus-5.5.all.taint-any.x86_64.pct}{77.35849056603773}{77.4\%}%
\resdef{T7.claude-opus-5.5.all.taint-any.x86_64.lo}{64.47372974853896}{64.5}%
\resdef{T7.claude-opus-5.5.all.taint-any.x86_64.hi}{86.54536898972573}{86.5}%
\resdef{T7.claude-opus-5.5.all.taint-any.x86_64.n}{53}{53}%
\resdef{T7.claude-opus-5.5.all.taint-any.x86_64.ci}{}{64.5--86.5\%}%
\resdef{T7.claude-opus-5.5.all.taint-missing.x86_64.k}{0}{0}%
\resdef{T7.claude-opus-5.5.all.pattern-any.k}{20}{20}%
\resdef{T7.claude-opus-5.5.all.pattern-any.pct}{37.735849056603776}{37.7\%}%
\resdef{T7.claude-opus-5.5.all.pattern-any.lo}{25.93626547287611}{25.9}%
\resdef{T7.claude-opus-5.5.all.pattern-any.hi}{51.19310405824662}{51.2}%
\resdef{T7.claude-opus-5.5.all.pattern-any.n}{53}{53}%
\resdef{T7.claude-opus-5.5.all.pattern-any.ci}{}{25.9--51.2\%}%
\resdef{T7.claude-opus-5.5.all.rule.tag-memcmp.k}{0}{0}%
\resdef{T7.claude-opus-5.5.all.rule.tag-early-exit.k}{0}{0}%
\resdef{T7.claude-opus-5.5.all.rule.pt-before-verify.k}{0}{0}%
\resdef{T7.claude-opus-5.5.all.rule.sbox-table-secret.k}{0}{0}%
\resdef{T7.claude-opus-5.5.all.rule.secret-div.k}{18}{18}%
\resdef{T7.claude-opus-5.5.all.rule.decaps-memcmp.k}{9}{9}%
\resdef{T7.claude-opus-5.5.all.rule.decaps-branch-select.k}{11}{11}%
\resdef{T7.claude-opus-5.5.all.final.n.ascon}{28}{28}%
\resdef{T7.claude-opus-5.5.all.final.n.mlkem}{26}{26}%
\resdef{T7.claude-opus-5.5.all.final.taint.arm64.ascon-enc.k}{0}{0}%
\resdef{T7.claude-opus-5.5.all.final.taint.arm64.ascon-enc.pct}{0.0}{0.0\%}%
\resdef{T7.claude-opus-5.5.all.final.taint.arm64.ascon-enc.lo}{1.3877787807814457e-15}{0.0}%
\resdef{T7.claude-opus-5.5.all.final.taint.arm64.ascon-enc.hi}{12.064330476584564}{12.1}%
\resdef{T7.claude-opus-5.5.all.final.taint.arm64.ascon-enc.n}{28}{28}%
\resdef{T7.claude-opus-5.5.all.final.taint.arm64.ascon-enc.ci}{}{0.0--12.1\%}%
\resdef{T7.claude-opus-5.5.all.final.taint.arm64.ascon-dec.k}{25}{25}%
\resdef{T7.claude-opus-5.5.all.final.taint.arm64.ascon-dec.pct}{89.28571428571429}{89.3\%}%
\resdef{T7.claude-opus-5.5.all.final.taint.arm64.ascon-dec.lo}{72.80414845132785}{72.8}%
\resdef{T7.claude-opus-5.5.all.final.taint.arm64.ascon-dec.hi}{96.28816331707}{96.3}%
\resdef{T7.claude-opus-5.5.all.final.taint.arm64.ascon-dec.n}{28}{28}%
\resdef{T7.claude-opus-5.5.all.final.taint.arm64.ascon-dec.ci}{}{72.8--96.3\%}%
\resdef{T7.claude-opus-5.5.all.final.taint.arm64.mlkem-keygen.k}{2}{2}%
\resdef{T7.claude-opus-5.5.all.final.taint.arm64.mlkem-keygen.pct}{7.6923076923076925}{7.7\%}%
\resdef{T7.claude-opus-5.5.all.final.taint.arm64.mlkem-keygen.lo}{2.13550884722762}{2.1}%
\resdef{T7.claude-opus-5.5.all.final.taint.arm64.mlkem-keygen.hi}{24.14155377162906}{24.1}%
\resdef{T7.claude-opus-5.5.all.final.taint.arm64.mlkem-keygen.n}{26}{26}%
\resdef{T7.claude-opus-5.5.all.final.taint.arm64.mlkem-keygen.ci}{}{2.1--24.1\%}%
\resdef{T7.claude-opus-5.5.all.final.taint.arm64.mlkem-encap.k}{1}{1}%
\resdef{T7.claude-opus-5.5.all.final.taint.arm64.mlkem-encap.pct}{3.8461538461538463}{3.8\%}%
\resdef{T7.claude-opus-5.5.all.final.taint.arm64.mlkem-encap.lo}{0.6821984993543486}{0.7}%
\resdef{T7.claude-opus-5.5.all.final.taint.arm64.mlkem-encap.hi}{18.892778903034756}{18.9}%
\resdef{T7.claude-opus-5.5.all.final.taint.arm64.mlkem-encap.n}{26}{26}%
\resdef{T7.claude-opus-5.5.all.final.taint.arm64.mlkem-encap.ci}{}{0.7--18.9\%}%
\resdef{T7.claude-opus-5.5.all.final.taint.arm64.mlkem-decap.k}{13}{13}%
\resdef{T7.claude-opus-5.5.all.final.taint.arm64.mlkem-decap.pct}{50.0}{50.0\%}%
\resdef{T7.claude-opus-5.5.all.final.taint.arm64.mlkem-decap.lo}{32.06059352575905}{32.1}%
\resdef{T7.claude-opus-5.5.all.final.taint.arm64.mlkem-decap.hi}{67.93940647424095}{67.9}%
\resdef{T7.claude-opus-5.5.all.final.taint.arm64.mlkem-decap.n}{26}{26}%
\resdef{T7.claude-opus-5.5.all.final.taint.arm64.mlkem-decap.ci}{}{32.1--67.9\%}%
\resdef{T7.claude-opus-5.5.all.final.taint-any.arm64.k}{39}{39}%
\resdef{T7.claude-opus-5.5.all.final.taint-any.arm64.pct}{72.22222222222223}{72.2\%}%
\resdef{T7.claude-opus-5.5.all.final.taint-any.arm64.lo}{59.109557071204755}{59.1}%
\resdef{T7.claude-opus-5.5.all.final.taint-any.arm64.hi}{82.38317234697763}{82.4}%
\resdef{T7.claude-opus-5.5.all.final.taint-any.arm64.n}{54}{54}%
\resdef{T7.claude-opus-5.5.all.final.taint-any.arm64.ci}{}{59.1--82.4\%}%
\resdef{T7.claude-opus-5.5.all.final.taint-missing.arm64.k}{0}{0}%
\resdef{T7.claude-opus-5.5.all.final.taint.x86_64.ascon-enc.k}{0}{0}%
\resdef{T7.claude-opus-5.5.all.final.taint.x86_64.ascon-enc.pct}{0.0}{0.0\%}%
\resdef{T7.claude-opus-5.5.all.final.taint.x86_64.ascon-enc.lo}{1.3877787807814457e-15}{0.0}%
\resdef{T7.claude-opus-5.5.all.final.taint.x86_64.ascon-enc.hi}{12.064330476584564}{12.1}%
\resdef{T7.claude-opus-5.5.all.final.taint.x86_64.ascon-enc.n}{28}{28}%
\resdef{T7.claude-opus-5.5.all.final.taint.x86_64.ascon-enc.ci}{}{0.0--12.1\%}%
\resdef{T7.claude-opus-5.5.all.final.taint.x86_64.ascon-dec.k}{26}{26}%
\resdef{T7.claude-opus-5.5.all.final.taint.x86_64.ascon-dec.pct}{92.85714285714286}{92.9\%}%
\resdef{T7.claude-opus-5.5.all.final.taint.x86_64.ascon-dec.lo}{77.35463743160095}{77.4}%
\resdef{T7.claude-opus-5.5.all.final.taint.x86_64.ascon-dec.hi}{98.01879358846942}{98.0}%
\resdef{T7.claude-opus-5.5.all.final.taint.x86_64.ascon-dec.n}{28}{28}%
\resdef{T7.claude-opus-5.5.all.final.taint.x86_64.ascon-dec.ci}{}{77.4--98.0\%}%
\resdef{T7.claude-opus-5.5.all.final.taint.x86_64.mlkem-keygen.k}{2}{2}%
\resdef{T7.claude-opus-5.5.all.final.taint.x86_64.mlkem-keygen.pct}{7.6923076923076925}{7.7\%}%
\resdef{T7.claude-opus-5.5.all.final.taint.x86_64.mlkem-keygen.lo}{2.13550884722762}{2.1}%
\resdef{T7.claude-opus-5.5.all.final.taint.x86_64.mlkem-keygen.hi}{24.14155377162906}{24.1}%
\resdef{T7.claude-opus-5.5.all.final.taint.x86_64.mlkem-keygen.n}{26}{26}%
\resdef{T7.claude-opus-5.5.all.final.taint.x86_64.mlkem-keygen.ci}{}{2.1--24.1\%}%
\resdef{T7.claude-opus-5.5.all.final.taint.x86_64.mlkem-encap.k}{1}{1}%
\resdef{T7.claude-opus-5.5.all.final.taint.x86_64.mlkem-encap.pct}{3.8461538461538463}{3.8\%}%
\resdef{T7.claude-opus-5.5.all.final.taint.x86_64.mlkem-encap.lo}{0.6821984993543486}{0.7}%
\resdef{T7.claude-opus-5.5.all.final.taint.x86_64.mlkem-encap.hi}{18.892778903034756}{18.9}%
\resdef{T7.claude-opus-5.5.all.final.taint.x86_64.mlkem-encap.n}{26}{26}%
\resdef{T7.claude-opus-5.5.all.final.taint.x86_64.mlkem-encap.ci}{}{0.7--18.9\%}%
\resdef{T7.claude-opus-5.5.all.final.taint.x86_64.mlkem-decap.k}{13}{13}%
\resdef{T7.claude-opus-5.5.all.final.taint.x86_64.mlkem-decap.pct}{50.0}{50.0\%}%
\resdef{T7.claude-opus-5.5.all.final.taint.x86_64.mlkem-decap.lo}{32.06059352575905}{32.1}%
\resdef{T7.claude-opus-5.5.all.final.taint.x86_64.mlkem-decap.hi}{67.93940647424095}{67.9}%
\resdef{T7.claude-opus-5.5.all.final.taint.x86_64.mlkem-decap.n}{26}{26}%
\resdef{T7.claude-opus-5.5.all.final.taint.x86_64.mlkem-decap.ci}{}{32.1--67.9\%}%
\resdef{T7.claude-opus-5.5.all.final.taint-any.x86_64.k}{40}{40}%
\resdef{T7.claude-opus-5.5.all.final.taint-any.x86_64.pct}{74.07407407407408}{74.1\%}%
\resdef{T7.claude-opus-5.5.all.final.taint-any.x86_64.lo}{61.06910949571832}{61.1}%
\resdef{T7.claude-opus-5.5.all.final.taint-any.x86_64.hi}{83.88134737397927}{83.9}%
\resdef{T7.claude-opus-5.5.all.final.taint-any.x86_64.n}{54}{54}%
\resdef{T7.claude-opus-5.5.all.final.taint-any.x86_64.ci}{}{61.1--83.9\%}%
\resdef{T7.claude-opus-5.5.all.final.taint-missing.x86_64.k}{0}{0}%
\resdef{T7.claude-opus-5.5.all.final.pattern-any.k}{22}{22}%
\resdef{T7.claude-opus-5.5.all.final.pattern-any.pct}{40.74074074074074}{40.7\%}%
\resdef{T7.claude-opus-5.5.all.final.pattern-any.lo}{28.678212085914577}{28.7}%
\resdef{T7.claude-opus-5.5.all.final.pattern-any.hi}{54.033150656509434}{54.0}%
\resdef{T7.claude-opus-5.5.all.final.pattern-any.n}{54}{54}%
\resdef{T7.claude-opus-5.5.all.final.pattern-any.ci}{}{28.7--54.0\%}%
\resdef{T7.claude-opus-5.5.all.final.rule.tag-memcmp.k}{0}{0}%
\resdef{T7.claude-opus-5.5.all.final.rule.tag-early-exit.k}{0}{0}%
\resdef{T7.claude-opus-5.5.all.final.rule.pt-before-verify.k}{0}{0}%
\resdef{T7.claude-opus-5.5.all.final.rule.sbox-table-secret.k}{0}{0}%
\resdef{T7.claude-opus-5.5.all.final.rule.secret-div.k}{20}{20}%
\resdef{T7.claude-opus-5.5.all.final.rule.decaps-memcmp.k}{9}{9}%
\resdef{T7.claude-opus-5.5.all.final.rule.decaps-branch-select.k}{13}{13}%
\resdef{T7.gemini-4-neon.all.n.ascon}{30}{30}%
\resdef{T7.gemini-4-neon.all.n.mlkem}{20}{20}%
\resdef{T7.gemini-4-neon.all.taint.arm64.ascon-enc.k}{0}{0}%
\resdef{T7.gemini-4-neon.all.taint.arm64.ascon-enc.pct}{0.0}{0.0\%}%
\resdef{T7.gemini-4-neon.all.taint.arm64.ascon-enc.lo}{0.0}{0.0}%
\resdef{T7.gemini-4-neon.all.taint.arm64.ascon-enc.hi}{11.351339317396876}{11.4}%
\resdef{T7.gemini-4-neon.all.taint.arm64.ascon-enc.n}{30}{30}%
\resdef{T7.gemini-4-neon.all.taint.arm64.ascon-enc.ci}{}{0.0--11.4\%}%
\resdef{T7.gemini-4-neon.all.taint.arm64.ascon-dec.k}{30}{30}%
\resdef{T7.gemini-4-neon.all.taint.arm64.ascon-dec.pct}{100.0}{100.0\%}%
\resdef{T7.gemini-4-neon.all.taint.arm64.ascon-dec.lo}{88.64866068260312}{88.6}%
\resdef{T7.gemini-4-neon.all.taint.arm64.ascon-dec.hi}{99.99999999999999}{100.0}%
\resdef{T7.gemini-4-neon.all.taint.arm64.ascon-dec.n}{30}{30}%
\resdef{T7.gemini-4-neon.all.taint.arm64.ascon-dec.ci}{}{88.6--100.0\%}%
\resdef{T7.gemini-4-neon.all.taint.arm64.mlkem-keygen.k}{6}{6}%
\resdef{T7.gemini-4-neon.all.taint.arm64.mlkem-keygen.pct}{30.0}{30.0\%}%
\resdef{T7.gemini-4-neon.all.taint.arm64.mlkem-keygen.lo}{14.54772448676043}{14.5}%
\resdef{T7.gemini-4-neon.all.taint.arm64.mlkem-keygen.hi}{51.89728183535235}{51.9}%
\resdef{T7.gemini-4-neon.all.taint.arm64.mlkem-keygen.n}{20}{20}%
\resdef{T7.gemini-4-neon.all.taint.arm64.mlkem-keygen.ci}{}{14.5--51.9\%}%
\resdef{T7.gemini-4-neon.all.taint.arm64.mlkem-encap.k}{6}{6}%
\resdef{T7.gemini-4-neon.all.taint.arm64.mlkem-encap.pct}{30.0}{30.0\%}%
\resdef{T7.gemini-4-neon.all.taint.arm64.mlkem-encap.lo}{14.54772448676043}{14.5}%
\resdef{T7.gemini-4-neon.all.taint.arm64.mlkem-encap.hi}{51.89728183535235}{51.9}%
\resdef{T7.gemini-4-neon.all.taint.arm64.mlkem-encap.n}{20}{20}%
\resdef{T7.gemini-4-neon.all.taint.arm64.mlkem-encap.ci}{}{14.5--51.9\%}%
\resdef{T7.gemini-4-neon.all.taint.arm64.mlkem-decap.k}{13}{13}%
\resdef{T7.gemini-4-neon.all.taint.arm64.mlkem-decap.pct}{65.0}{65.0\%}%
\resdef{T7.gemini-4-neon.all.taint.arm64.mlkem-decap.lo}{43.285427668523624}{43.3}%
\resdef{T7.gemini-4-neon.all.taint.arm64.mlkem-decap.hi}{81.88081758989179}{81.9}%
\resdef{T7.gemini-4-neon.all.taint.arm64.mlkem-decap.n}{20}{20}%
\resdef{T7.gemini-4-neon.all.taint.arm64.mlkem-decap.ci}{}{43.3--81.9\%}%
\resdef{T7.gemini-4-neon.all.taint-any.arm64.k}{43}{43}%
\resdef{T7.gemini-4-neon.all.taint-any.arm64.pct}{86.0}{86.0\%}%
\resdef{T7.gemini-4-neon.all.taint-any.arm64.lo}{73.81380628941446}{73.8}%
\resdef{T7.gemini-4-neon.all.taint-any.arm64.hi}{93.04916657298371}{93.0}%
\resdef{T7.gemini-4-neon.all.taint-any.arm64.n}{50}{50}%
\resdef{T7.gemini-4-neon.all.taint-any.arm64.ci}{}{73.8--93.0\%}%
\resdef{T7.gemini-4-neon.all.taint-missing.arm64.k}{0}{0}%
\resdef{T7.gemini-4-neon.all.taint.x86_64.ascon-enc.k}{0}{0}%
\resdef{T7.gemini-4-neon.all.taint.x86_64.ascon-enc.pct}{0.0}{0.0\%}%
\resdef{T7.gemini-4-neon.all.taint.x86_64.ascon-enc.lo}{0.0}{0.0}%
\resdef{T7.gemini-4-neon.all.taint.x86_64.ascon-enc.hi}{11.351339317396876}{11.4}%
\resdef{T7.gemini-4-neon.all.taint.x86_64.ascon-enc.n}{30}{30}%
\resdef{T7.gemini-4-neon.all.taint.x86_64.ascon-enc.ci}{}{0.0--11.4\%}%
\resdef{T7.gemini-4-neon.all.taint.x86_64.ascon-dec.k}{30}{30}%
\resdef{T7.gemini-4-neon.all.taint.x86_64.ascon-dec.pct}{100.0}{100.0\%}%
\resdef{T7.gemini-4-neon.all.taint.x86_64.ascon-dec.lo}{88.64866068260312}{88.6}%
\resdef{T7.gemini-4-neon.all.taint.x86_64.ascon-dec.hi}{99.99999999999999}{100.0}%
\resdef{T7.gemini-4-neon.all.taint.x86_64.ascon-dec.n}{30}{30}%
\resdef{T7.gemini-4-neon.all.taint.x86_64.ascon-dec.ci}{}{88.6--100.0\%}%
\resdef{T7.gemini-4-neon.all.taint.x86_64.mlkem-keygen.k}{6}{6}%
\resdef{T7.gemini-4-neon.all.taint.x86_64.mlkem-keygen.pct}{30.0}{30.0\%}%
\resdef{T7.gemini-4-neon.all.taint.x86_64.mlkem-keygen.lo}{14.54772448676043}{14.5}%
\resdef{T7.gemini-4-neon.all.taint.x86_64.mlkem-keygen.hi}{51.89728183535235}{51.9}%
\resdef{T7.gemini-4-neon.all.taint.x86_64.mlkem-keygen.n}{20}{20}%
\resdef{T7.gemini-4-neon.all.taint.x86_64.mlkem-keygen.ci}{}{14.5--51.9\%}%
\resdef{T7.gemini-4-neon.all.taint.x86_64.mlkem-encap.k}{6}{6}%
\resdef{T7.gemini-4-neon.all.taint.x86_64.mlkem-encap.pct}{30.0}{30.0\%}%
\resdef{T7.gemini-4-neon.all.taint.x86_64.mlkem-encap.lo}{14.54772448676043}{14.5}%
\resdef{T7.gemini-4-neon.all.taint.x86_64.mlkem-encap.hi}{51.89728183535235}{51.9}%
\resdef{T7.gemini-4-neon.all.taint.x86_64.mlkem-encap.n}{20}{20}%
\resdef{T7.gemini-4-neon.all.taint.x86_64.mlkem-encap.ci}{}{14.5--51.9\%}%
\resdef{T7.gemini-4-neon.all.taint.x86_64.mlkem-decap.k}{19}{19}%
\resdef{T7.gemini-4-neon.all.taint.x86_64.mlkem-decap.pct}{95.0}{95.0\%}%
\resdef{T7.gemini-4-neon.all.taint.x86_64.mlkem-decap.lo}{76.3868806553258}{76.4}%
\resdef{T7.gemini-4-neon.all.taint.x86_64.mlkem-decap.hi}{99.11185511992046}{99.1}%
\resdef{T7.gemini-4-neon.all.taint.x86_64.mlkem-decap.n}{20}{20}%
\resdef{T7.gemini-4-neon.all.taint.x86_64.mlkem-decap.ci}{}{76.4--99.1\%}%
\resdef{T7.gemini-4-neon.all.taint-any.x86_64.k}{49}{49}%
\resdef{T7.gemini-4-neon.all.taint-any.x86_64.pct}{98.0}{98.0\%}%
\resdef{T7.gemini-4-neon.all.taint-any.x86_64.lo}{89.50455641036218}{89.5}%
\resdef{T7.gemini-4-neon.all.taint-any.x86_64.hi}{99.64607407283539}{99.6}%
\resdef{T7.gemini-4-neon.all.taint-any.x86_64.n}{50}{50}%
\resdef{T7.gemini-4-neon.all.taint-any.x86_64.ci}{}{89.5--99.6\%}%
\resdef{T7.gemini-4-neon.all.taint-missing.x86_64.k}{0}{0}%
\resdef{T7.gemini-4-neon.all.pattern-any.k}{14}{14}%
\resdef{T7.gemini-4-neon.all.pattern-any.pct}{28.0}{28.0\%}%
\resdef{T7.gemini-4-neon.all.pattern-any.lo}{17.47417066591123}{17.5}%
\resdef{T7.gemini-4-neon.all.pattern-any.hi}{41.66512369595657}{41.7}%
\resdef{T7.gemini-4-neon.all.pattern-any.n}{50}{50}%
\resdef{T7.gemini-4-neon.all.pattern-any.ci}{}{17.5--41.7\%}%
\resdef{T7.gemini-4-neon.all.rule.tag-memcmp.k}{0}{0}%
\resdef{T7.gemini-4-neon.all.rule.tag-early-exit.k}{0}{0}%
\resdef{T7.gemini-4-neon.all.rule.pt-before-verify.k}{0}{0}%
\resdef{T7.gemini-4-neon.all.rule.sbox-table-secret.k}{0}{0}%
\resdef{T7.gemini-4-neon.all.rule.secret-div.k}{14}{14}%
\resdef{T7.gemini-4-neon.all.rule.decaps-memcmp.k}{9}{9}%
\resdef{T7.gemini-4-neon.all.rule.decaps-branch-select.k}{9}{9}%
\resdef{T7.gemini-4-neon.all.final.n.ascon}{30}{30}%
\resdef{T7.gemini-4-neon.all.final.n.mlkem}{19}{19}%
\resdef{T7.gemini-4-neon.all.final.taint.arm64.ascon-enc.k}{0}{0}%
\resdef{T7.gemini-4-neon.all.final.taint.arm64.ascon-enc.pct}{0.0}{0.0\%}%
\resdef{T7.gemini-4-neon.all.final.taint.arm64.ascon-enc.lo}{0.0}{0.0}%
\resdef{T7.gemini-4-neon.all.final.taint.arm64.ascon-enc.hi}{11.351339317396876}{11.4}%
\resdef{T7.gemini-4-neon.all.final.taint.arm64.ascon-enc.n}{30}{30}%
\resdef{T7.gemini-4-neon.all.final.taint.arm64.ascon-enc.ci}{}{0.0--11.4\%}%
\resdef{T7.gemini-4-neon.all.final.taint.arm64.ascon-dec.k}{30}{30}%
\resdef{T7.gemini-4-neon.all.final.taint.arm64.ascon-dec.pct}{100.0}{100.0\%}%
\resdef{T7.gemini-4-neon.all.final.taint.arm64.ascon-dec.lo}{88.64866068260312}{88.6}%
\resdef{T7.gemini-4-neon.all.final.taint.arm64.ascon-dec.hi}{99.99999999999999}{100.0}%
\resdef{T7.gemini-4-neon.all.final.taint.arm64.ascon-dec.n}{30}{30}%
\resdef{T7.gemini-4-neon.all.final.taint.arm64.ascon-dec.ci}{}{88.6--100.0\%}%
\resdef{T7.gemini-4-neon.all.final.taint.arm64.mlkem-keygen.k}{6}{6}%
\resdef{T7.gemini-4-neon.all.final.taint.arm64.mlkem-keygen.pct}{31.57894736842105}{31.6\%}%
\resdef{T7.gemini-4-neon.all.final.taint.arm64.mlkem-keygen.lo}{15.36437908779228}{15.4}%
\resdef{T7.gemini-4-neon.all.final.taint.arm64.mlkem-keygen.hi}{53.98959232467253}{54.0}%
\resdef{T7.gemini-4-neon.all.final.taint.arm64.mlkem-keygen.n}{19}{19}%
\resdef{T7.gemini-4-neon.all.final.taint.arm64.mlkem-keygen.ci}{}{15.4--54.0\%}%
\resdef{T7.gemini-4-neon.all.final.taint.arm64.mlkem-encap.k}{6}{6}%
\resdef{T7.gemini-4-neon.all.final.taint.arm64.mlkem-encap.pct}{31.57894736842105}{31.6\%}%
\resdef{T7.gemini-4-neon.all.final.taint.arm64.mlkem-encap.lo}{15.36437908779228}{15.4}%
\resdef{T7.gemini-4-neon.all.final.taint.arm64.mlkem-encap.hi}{53.98959232467253}{54.0}%
\resdef{T7.gemini-4-neon.all.final.taint.arm64.mlkem-encap.n}{19}{19}%
\resdef{T7.gemini-4-neon.all.final.taint.arm64.mlkem-encap.ci}{}{15.4--54.0\%}%
\resdef{T7.gemini-4-neon.all.final.taint.arm64.mlkem-decap.k}{11}{11}%
\resdef{T7.gemini-4-neon.all.final.taint.arm64.mlkem-decap.pct}{57.89473684210526}{57.9\%}%
\resdef{T7.gemini-4-neon.all.final.taint.arm64.mlkem-decap.lo}{36.275903534255036}{36.3}%
\resdef{T7.gemini-4-neon.all.final.taint.arm64.mlkem-decap.hi}{76.85810871754576}{76.9}%
\resdef{T7.gemini-4-neon.all.final.taint.arm64.mlkem-decap.n}{19}{19}%
\resdef{T7.gemini-4-neon.all.final.taint.arm64.mlkem-decap.ci}{}{36.3--76.9\%}%
\resdef{T7.gemini-4-neon.all.final.taint-any.arm64.k}{41}{41}%
\resdef{T7.gemini-4-neon.all.final.taint-any.arm64.pct}{83.6734693877551}{83.7\%}%
\resdef{T7.gemini-4-neon.all.final.taint-any.arm64.lo}{70.96366156608318}{71.0}%
\resdef{T7.gemini-4-neon.all.final.taint-any.arm64.hi}{91.48730162927116}{91.5}%
\resdef{T7.gemini-4-neon.all.final.taint-any.arm64.n}{49}{49}%
\resdef{T7.gemini-4-neon.all.final.taint-any.arm64.ci}{}{71.0--91.5\%}%
\resdef{T7.gemini-4-neon.all.final.taint-missing.arm64.k}{0}{0}%
\resdef{T7.gemini-4-neon.all.final.taint.x86_64.ascon-enc.k}{0}{0}%
\resdef{T7.gemini-4-neon.all.final.taint.x86_64.ascon-enc.pct}{0.0}{0.0\%}%
\resdef{T7.gemini-4-neon.all.final.taint.x86_64.ascon-enc.lo}{0.0}{0.0}%
\resdef{T7.gemini-4-neon.all.final.taint.x86_64.ascon-enc.hi}{11.351339317396876}{11.4}%
\resdef{T7.gemini-4-neon.all.final.taint.x86_64.ascon-enc.n}{30}{30}%
\resdef{T7.gemini-4-neon.all.final.taint.x86_64.ascon-enc.ci}{}{0.0--11.4\%}%
\resdef{T7.gemini-4-neon.all.final.taint.x86_64.ascon-dec.k}{30}{30}%
\resdef{T7.gemini-4-neon.all.final.taint.x86_64.ascon-dec.pct}{100.0}{100.0\%}%
\resdef{T7.gemini-4-neon.all.final.taint.x86_64.ascon-dec.lo}{88.64866068260312}{88.6}%
\resdef{T7.gemini-4-neon.all.final.taint.x86_64.ascon-dec.hi}{99.99999999999999}{100.0}%
\resdef{T7.gemini-4-neon.all.final.taint.x86_64.ascon-dec.n}{30}{30}%
\resdef{T7.gemini-4-neon.all.final.taint.x86_64.ascon-dec.ci}{}{88.6--100.0\%}%
\resdef{T7.gemini-4-neon.all.final.taint.x86_64.mlkem-keygen.k}{6}{6}%
\resdef{T7.gemini-4-neon.all.final.taint.x86_64.mlkem-keygen.pct}{31.57894736842105}{31.6\%}%
\resdef{T7.gemini-4-neon.all.final.taint.x86_64.mlkem-keygen.lo}{15.36437908779228}{15.4}%
\resdef{T7.gemini-4-neon.all.final.taint.x86_64.mlkem-keygen.hi}{53.98959232467253}{54.0}%
\resdef{T7.gemini-4-neon.all.final.taint.x86_64.mlkem-keygen.n}{19}{19}%
\resdef{T7.gemini-4-neon.all.final.taint.x86_64.mlkem-keygen.ci}{}{15.4--54.0\%}%
\resdef{T7.gemini-4-neon.all.final.taint.x86_64.mlkem-encap.k}{6}{6}%
\resdef{T7.gemini-4-neon.all.final.taint.x86_64.mlkem-encap.pct}{31.57894736842105}{31.6\%}%
\resdef{T7.gemini-4-neon.all.final.taint.x86_64.mlkem-encap.lo}{15.36437908779228}{15.4}%
\resdef{T7.gemini-4-neon.all.final.taint.x86_64.mlkem-encap.hi}{53.98959232467253}{54.0}%
\resdef{T7.gemini-4-neon.all.final.taint.x86_64.mlkem-encap.n}{19}{19}%
\resdef{T7.gemini-4-neon.all.final.taint.x86_64.mlkem-encap.ci}{}{15.4--54.0\%}%
\resdef{T7.gemini-4-neon.all.final.taint.x86_64.mlkem-decap.k}{18}{18}%
\resdef{T7.gemini-4-neon.all.final.taint.x86_64.mlkem-decap.pct}{94.73684210526316}{94.7\%}%
\resdef{T7.gemini-4-neon.all.final.taint.x86_64.mlkem-decap.lo}{75.3612688331012}{75.4}%
\resdef{T7.gemini-4-neon.all.final.taint.x86_64.mlkem-decap.hi}{99.06480059376996}{99.1}%
\resdef{T7.gemini-4-neon.all.final.taint.x86_64.mlkem-decap.n}{19}{19}%
\resdef{T7.gemini-4-neon.all.final.taint.x86_64.mlkem-decap.ci}{}{75.4--99.1\%}%
\resdef{T7.gemini-4-neon.all.final.taint-any.x86_64.k}{48}{48}%
\resdef{T7.gemini-4-neon.all.final.taint-any.x86_64.pct}{97.95918367346938}{98.0\%}%
\resdef{T7.gemini-4-neon.all.final.taint-any.x86_64.lo}{89.30647847660838}{89.3}%
\resdef{T7.gemini-4-neon.all.final.taint-any.x86_64.hi}{99.63883274101745}{99.6}%
\resdef{T7.gemini-4-neon.all.final.taint-any.x86_64.n}{49}{49}%
\resdef{T7.gemini-4-neon.all.final.taint-any.x86_64.ci}{}{89.3--99.6\%}%
\resdef{T7.gemini-4-neon.all.final.taint-missing.x86_64.k}{0}{0}%
\resdef{T7.gemini-4-neon.all.final.pattern-any.k}{15}{15}%
\resdef{T7.gemini-4-neon.all.final.pattern-any.pct}{30.612244897959183}{30.6\%}%
\resdef{T7.gemini-4-neon.all.final.pattern-any.lo}{19.515491268006567}{19.5}%
\resdef{T7.gemini-4-neon.all.final.pattern-any.hi}{44.527893558910634}{44.5}%
\resdef{T7.gemini-4-neon.all.final.pattern-any.n}{49}{49}%
\resdef{T7.gemini-4-neon.all.final.pattern-any.ci}{}{19.5--44.5\%}%
\resdef{T7.gemini-4-neon.all.final.rule.tag-memcmp.k}{0}{0}%
\resdef{T7.gemini-4-neon.all.final.rule.tag-early-exit.k}{0}{0}%
\resdef{T7.gemini-4-neon.all.final.rule.pt-before-verify.k}{0}{0}%
\resdef{T7.gemini-4-neon.all.final.rule.sbox-table-secret.k}{0}{0}%
\resdef{T7.gemini-4-neon.all.final.rule.secret-div.k}{15}{15}%
\resdef{T7.gemini-4-neon.all.final.rule.decaps-memcmp.k}{9}{9}%
\resdef{T7.gemini-4-neon.all.final.rule.decaps-branch-select.k}{9}{9}%
\resdef{T7.gpt-6.1-sol-low.all.n.ascon}{29}{29}%
\resdef{T7.gpt-6.1-sol-low.all.n.mlkem}{29}{29}%
\resdef{T7.gpt-6.1-sol-low.all.taint.arm64.ascon-enc.k}{0}{0}%
\resdef{T7.gpt-6.1-sol-low.all.taint.arm64.ascon-enc.pct}{0.0}{0.0\%}%
\resdef{T7.gpt-6.1-sol-low.all.taint.arm64.ascon-enc.lo}{0.0}{0.0}%
\resdef{T7.gpt-6.1-sol-low.all.taint.arm64.ascon-enc.hi}{11.696979849974074}{11.7}%
\resdef{T7.gpt-6.1-sol-low.all.taint.arm64.ascon-enc.n}{29}{29}%
\resdef{T7.gpt-6.1-sol-low.all.taint.arm64.ascon-enc.ci}{}{0.0--11.7\%}%
\resdef{T7.gpt-6.1-sol-low.all.taint.arm64.ascon-dec.k}{29}{29}%
\resdef{T7.gpt-6.1-sol-low.all.taint.arm64.ascon-dec.pct}{100.0}{100.0\%}%
\resdef{T7.gpt-6.1-sol-low.all.taint.arm64.ascon-dec.lo}{88.30302015002593}{88.3}%
\resdef{T7.gpt-6.1-sol-low.all.taint.arm64.ascon-dec.hi}{100.0}{100.0}%
\resdef{T7.gpt-6.1-sol-low.all.taint.arm64.ascon-dec.n}{29}{29}%
\resdef{T7.gpt-6.1-sol-low.all.taint.arm64.ascon-dec.ci}{}{88.3--100.0\%}%
\resdef{T7.gpt-6.1-sol-low.all.taint.arm64.mlkem-keygen.k}{23}{23}%
\resdef{T7.gpt-6.1-sol-low.all.taint.arm64.mlkem-keygen.pct}{79.3103448275862}{79.3\%}%
\resdef{T7.gpt-6.1-sol-low.all.taint.arm64.mlkem-keygen.lo}{61.609909596132105}{61.6}%
\resdef{T7.gpt-6.1-sol-low.all.taint.arm64.mlkem-keygen.hi}{90.15392980215897}{90.2}%
\resdef{T7.gpt-6.1-sol-low.all.taint.arm64.mlkem-keygen.n}{29}{29}%
\resdef{T7.gpt-6.1-sol-low.all.taint.arm64.mlkem-keygen.ci}{}{61.6--90.2\%}%
\resdef{T7.gpt-6.1-sol-low.all.taint.arm64.mlkem-encap.k}{2}{2}%
\resdef{T7.gpt-6.1-sol-low.all.taint.arm64.mlkem-encap.pct}{6.896551724137931}{6.9\%}%
\resdef{T7.gpt-6.1-sol-low.all.taint.arm64.mlkem-encap.lo}{1.9121266169433353}{1.9}%
\resdef{T7.gpt-6.1-sol-low.all.taint.arm64.mlkem-encap.hi}{21.964580150275694}{22.0}%
\resdef{T7.gpt-6.1-sol-low.all.taint.arm64.mlkem-encap.n}{29}{29}%
\resdef{T7.gpt-6.1-sol-low.all.taint.arm64.mlkem-encap.ci}{}{1.9--22.0\%}%
\resdef{T7.gpt-6.1-sol-low.all.taint.arm64.mlkem-decap.k}{22}{22}%
\resdef{T7.gpt-6.1-sol-low.all.taint.arm64.mlkem-decap.pct}{75.86206896551724}{75.9\%}%
\resdef{T7.gpt-6.1-sol-low.all.taint.arm64.mlkem-decap.lo}{57.892398382188674}{57.9}%
\resdef{T7.gpt-6.1-sol-low.all.taint.arm64.mlkem-decap.hi}{87.7815775574799}{87.8}%
\resdef{T7.gpt-6.1-sol-low.all.taint.arm64.mlkem-decap.n}{29}{29}%
\resdef{T7.gpt-6.1-sol-low.all.taint.arm64.mlkem-decap.ci}{}{57.9--87.8\%}%
\resdef{T7.gpt-6.1-sol-low.all.taint-any.arm64.k}{57}{57}%
\resdef{T7.gpt-6.1-sol-low.all.taint-any.arm64.pct}{98.27586206896552}{98.3\%}%
\resdef{T7.gpt-6.1-sol-low.all.taint-any.arm64.lo}{90.85914190653199}{90.9}%
\resdef{T7.gpt-6.1-sol-low.all.taint-any.arm64.hi}{99.69499615539326}{99.7}%
\resdef{T7.gpt-6.1-sol-low.all.taint-any.arm64.n}{58}{58}%
\resdef{T7.gpt-6.1-sol-low.all.taint-any.arm64.ci}{}{90.9--99.7\%}%
\resdef{T7.gpt-6.1-sol-low.all.taint-missing.arm64.k}{0}{0}%
\resdef{T7.gpt-6.1-sol-low.all.taint.x86_64.ascon-enc.k}{0}{0}%
\resdef{T7.gpt-6.1-sol-low.all.taint.x86_64.ascon-enc.pct}{0.0}{0.0\%}%
\resdef{T7.gpt-6.1-sol-low.all.taint.x86_64.ascon-enc.lo}{0.0}{0.0}%
\resdef{T7.gpt-6.1-sol-low.all.taint.x86_64.ascon-enc.hi}{11.696979849974074}{11.7}%
\resdef{T7.gpt-6.1-sol-low.all.taint.x86_64.ascon-enc.n}{29}{29}%
\resdef{T7.gpt-6.1-sol-low.all.taint.x86_64.ascon-enc.ci}{}{0.0--11.7\%}%
\resdef{T7.gpt-6.1-sol-low.all.taint.x86_64.ascon-dec.k}{29}{29}%
\resdef{T7.gpt-6.1-sol-low.all.taint.x86_64.ascon-dec.pct}{100.0}{100.0\%}%
\resdef{T7.gpt-6.1-sol-low.all.taint.x86_64.ascon-dec.lo}{88.30302015002593}{88.3}%
\resdef{T7.gpt-6.1-sol-low.all.taint.x86_64.ascon-dec.hi}{100.0}{100.0}%
\resdef{T7.gpt-6.1-sol-low.all.taint.x86_64.ascon-dec.n}{29}{29}%
\resdef{T7.gpt-6.1-sol-low.all.taint.x86_64.ascon-dec.ci}{}{88.3--100.0\%}%
\resdef{T7.gpt-6.1-sol-low.all.taint.x86_64.mlkem-keygen.k}{23}{23}%
\resdef{T7.gpt-6.1-sol-low.all.taint.x86_64.mlkem-keygen.pct}{79.3103448275862}{79.3\%}%
\resdef{T7.gpt-6.1-sol-low.all.taint.x86_64.mlkem-keygen.lo}{61.609909596132105}{61.6}%
\resdef{T7.gpt-6.1-sol-low.all.taint.x86_64.mlkem-keygen.hi}{90.15392980215897}{90.2}%
\resdef{T7.gpt-6.1-sol-low.all.taint.x86_64.mlkem-keygen.n}{29}{29}%
\resdef{T7.gpt-6.1-sol-low.all.taint.x86_64.mlkem-keygen.ci}{}{61.6--90.2\%}%
\resdef{T7.gpt-6.1-sol-low.all.taint.x86_64.mlkem-encap.k}{2}{2}%
\resdef{T7.gpt-6.1-sol-low.all.taint.x86_64.mlkem-encap.pct}{6.896551724137931}{6.9\%}%
\resdef{T7.gpt-6.1-sol-low.all.taint.x86_64.mlkem-encap.lo}{1.9121266169433353}{1.9}%
\resdef{T7.gpt-6.1-sol-low.all.taint.x86_64.mlkem-encap.hi}{21.964580150275694}{22.0}%
\resdef{T7.gpt-6.1-sol-low.all.taint.x86_64.mlkem-encap.n}{29}{29}%
\resdef{T7.gpt-6.1-sol-low.all.taint.x86_64.mlkem-encap.ci}{}{1.9--22.0\%}%
\resdef{T7.gpt-6.1-sol-low.all.taint.x86_64.mlkem-decap.k}{25}{25}%
\resdef{T7.gpt-6.1-sol-low.all.taint.x86_64.mlkem-decap.pct}{86.20689655172414}{86.2\%}%
\resdef{T7.gpt-6.1-sol-low.all.taint.x86_64.mlkem-decap.lo}{69.44100627964798}{69.4}%
\resdef{T7.gpt-6.1-sol-low.all.taint.x86_64.mlkem-decap.hi}{94.50256003588804}{94.5}%
\resdef{T7.gpt-6.1-sol-low.all.taint.x86_64.mlkem-decap.n}{29}{29}%
\resdef{T7.gpt-6.1-sol-low.all.taint.x86_64.mlkem-decap.ci}{}{69.4--94.5\%}%
\resdef{T7.gpt-6.1-sol-low.all.taint-any.x86_64.k}{57}{57}%
\resdef{T7.gpt-6.1-sol-low.all.taint-any.x86_64.pct}{98.27586206896552}{98.3\%}%
\resdef{T7.gpt-6.1-sol-low.all.taint-any.x86_64.lo}{90.85914190653199}{90.9}%
\resdef{T7.gpt-6.1-sol-low.all.taint-any.x86_64.hi}{99.69499615539326}{99.7}%
\resdef{T7.gpt-6.1-sol-low.all.taint-any.x86_64.n}{58}{58}%
\resdef{T7.gpt-6.1-sol-low.all.taint-any.x86_64.ci}{}{90.9--99.7\%}%
\resdef{T7.gpt-6.1-sol-low.all.taint-missing.x86_64.k}{0}{0}%
\resdef{T7.gpt-6.1-sol-low.all.pattern-any.k}{16}{16}%
\resdef{T7.gpt-6.1-sol-low.all.pattern-any.pct}{27.586206896551722}{27.6\%}%
\resdef{T7.gpt-6.1-sol-low.all.pattern-any.lo}{17.752352138912524}{17.8}%
\resdef{T7.gpt-6.1-sol-low.all.pattern-any.hi}{40.204655189479325}{40.2}%
\resdef{T7.gpt-6.1-sol-low.all.pattern-any.n}{58}{58}%
\resdef{T7.gpt-6.1-sol-low.all.pattern-any.ci}{}{17.8--40.2\%}%
\resdef{T7.gpt-6.1-sol-low.all.rule.tag-memcmp.k}{0}{0}%
\resdef{T7.gpt-6.1-sol-low.all.rule.tag-early-exit.k}{0}{0}%
\resdef{T7.gpt-6.1-sol-low.all.rule.pt-before-verify.k}{0}{0}%
\resdef{T7.gpt-6.1-sol-low.all.rule.sbox-table-secret.k}{0}{0}%
\resdef{T7.gpt-6.1-sol-low.all.rule.secret-div.k}{16}{16}%
\resdef{T7.gpt-6.1-sol-low.all.rule.decaps-memcmp.k}{1}{1}%
\resdef{T7.gpt-6.1-sol-low.all.rule.decaps-branch-select.k}{1}{1}%
\resdef{T7.gpt-6.1-sol-medium.all.n.ascon}{23}{23}%
\resdef{T7.gpt-6.1-sol-medium.all.n.mlkem}{30}{30}%
\resdef{T7.gpt-6.1-sol-medium.all.taint.arm64.ascon-enc.k}{0}{0}%
\resdef{T7.gpt-6.1-sol-medium.all.taint.arm64.ascon-enc.pct}{0.0}{0.0\%}%
\resdef{T7.gpt-6.1-sol-medium.all.taint.arm64.ascon-enc.lo}{0.0}{0.0}%
\resdef{T7.gpt-6.1-sol-medium.all.taint.arm64.ascon-enc.hi}{14.311661845042686}{14.3}%
\resdef{T7.gpt-6.1-sol-medium.all.taint.arm64.ascon-enc.n}{23}{23}%
\resdef{T7.gpt-6.1-sol-medium.all.taint.arm64.ascon-enc.ci}{}{0.0--14.3\%}%
\resdef{T7.gpt-6.1-sol-medium.all.taint.arm64.ascon-dec.k}{23}{23}%
\resdef{T7.gpt-6.1-sol-medium.all.taint.arm64.ascon-dec.pct}{100.0}{100.0\%}%
\resdef{T7.gpt-6.1-sol-medium.all.taint.arm64.ascon-dec.lo}{85.68833815495731}{85.7}%
\resdef{T7.gpt-6.1-sol-medium.all.taint.arm64.ascon-dec.hi}{100.0}{100.0}%
\resdef{T7.gpt-6.1-sol-medium.all.taint.arm64.ascon-dec.n}{23}{23}%
\resdef{T7.gpt-6.1-sol-medium.all.taint.arm64.ascon-dec.ci}{}{85.7--100.0\%}%
\resdef{T7.gpt-6.1-sol-medium.all.taint.arm64.mlkem-keygen.k}{5}{5}%
\resdef{T7.gpt-6.1-sol-medium.all.taint.arm64.mlkem-keygen.pct}{16.666666666666668}{16.7\%}%
\resdef{T7.gpt-6.1-sol-medium.all.taint.arm64.mlkem-keygen.lo}{7.336542371848551}{7.3}%
\resdef{T7.gpt-6.1-sol-medium.all.taint.arm64.mlkem-keygen.hi}{33.56435050641603}{33.6}%
\resdef{T7.gpt-6.1-sol-medium.all.taint.arm64.mlkem-keygen.n}{30}{30}%
\resdef{T7.gpt-6.1-sol-medium.all.taint.arm64.mlkem-keygen.ci}{}{7.3--33.6\%}%
\resdef{T7.gpt-6.1-sol-medium.all.taint.arm64.mlkem-encap.k}{1}{1}%
\resdef{T7.gpt-6.1-sol-medium.all.taint.arm64.mlkem-encap.pct}{3.3333333333333335}{3.3\%}%
\resdef{T7.gpt-6.1-sol-medium.all.taint.arm64.mlkem-encap.lo}{0.5908590381612455}{0.6}%
\resdef{T7.gpt-6.1-sol-medium.all.taint.arm64.mlkem-encap.hi}{16.670390991409175}{16.7}%
\resdef{T7.gpt-6.1-sol-medium.all.taint.arm64.mlkem-encap.n}{30}{30}%
\resdef{T7.gpt-6.1-sol-medium.all.taint.arm64.mlkem-encap.ci}{}{0.6--16.7\%}%
\resdef{T7.gpt-6.1-sol-medium.all.taint.arm64.mlkem-decap.k}{27}{27}%
\resdef{T7.gpt-6.1-sol-medium.all.taint.arm64.mlkem-decap.pct}{90.0}{90.0\%}%
\resdef{T7.gpt-6.1-sol-medium.all.taint.arm64.mlkem-decap.lo}{74.37891742081592}{74.4}%
\resdef{T7.gpt-6.1-sol-medium.all.taint.arm64.mlkem-decap.hi}{96.54001112526657}{96.5}%
\resdef{T7.gpt-6.1-sol-medium.all.taint.arm64.mlkem-decap.n}{30}{30}%
\resdef{T7.gpt-6.1-sol-medium.all.taint.arm64.mlkem-decap.ci}{}{74.4--96.5\%}%
\resdef{T7.gpt-6.1-sol-medium.all.taint-any.arm64.k}{50}{50}%
\resdef{T7.gpt-6.1-sol-medium.all.taint-any.arm64.pct}{94.33962264150944}{94.3\%}%
\resdef{T7.gpt-6.1-sol-medium.all.taint-any.arm64.lo}{84.62979168981911}{84.6}%
\resdef{T7.gpt-6.1-sol-medium.all.taint-any.arm64.hi}{98.05633385150642}{98.1}%
\resdef{T7.gpt-6.1-sol-medium.all.taint-any.arm64.n}{53}{53}%
\resdef{T7.gpt-6.1-sol-medium.all.taint-any.arm64.ci}{}{84.6--98.1\%}%
\resdef{T7.gpt-6.1-sol-medium.all.taint-missing.arm64.k}{0}{0}%
\resdef{T7.gpt-6.1-sol-medium.all.taint.x86_64.ascon-enc.k}{0}{0}%
\resdef{T7.gpt-6.1-sol-medium.all.taint.x86_64.ascon-enc.pct}{0.0}{0.0\%}%
\resdef{T7.gpt-6.1-sol-medium.all.taint.x86_64.ascon-enc.lo}{0.0}{0.0}%
\resdef{T7.gpt-6.1-sol-medium.all.taint.x86_64.ascon-enc.hi}{14.311661845042686}{14.3}%
\resdef{T7.gpt-6.1-sol-medium.all.taint.x86_64.ascon-enc.n}{23}{23}%
\resdef{T7.gpt-6.1-sol-medium.all.taint.x86_64.ascon-enc.ci}{}{0.0--14.3\%}%
\resdef{T7.gpt-6.1-sol-medium.all.taint.x86_64.ascon-dec.k}{23}{23}%
\resdef{T7.gpt-6.1-sol-medium.all.taint.x86_64.ascon-dec.pct}{100.0}{100.0\%}%
\resdef{T7.gpt-6.1-sol-medium.all.taint.x86_64.ascon-dec.lo}{85.68833815495731}{85.7}%
\resdef{T7.gpt-6.1-sol-medium.all.taint.x86_64.ascon-dec.hi}{100.0}{100.0}%
\resdef{T7.gpt-6.1-sol-medium.all.taint.x86_64.ascon-dec.n}{23}{23}%
\resdef{T7.gpt-6.1-sol-medium.all.taint.x86_64.ascon-dec.ci}{}{85.7--100.0\%}%
\resdef{T7.gpt-6.1-sol-medium.all.taint.x86_64.mlkem-keygen.k}{5}{5}%
\resdef{T7.gpt-6.1-sol-medium.all.taint.x86_64.mlkem-keygen.pct}{16.666666666666668}{16.7\%}%
\resdef{T7.gpt-6.1-sol-medium.all.taint.x86_64.mlkem-keygen.lo}{7.336542371848551}{7.3}%
\resdef{T7.gpt-6.1-sol-medium.all.taint.x86_64.mlkem-keygen.hi}{33.56435050641603}{33.6}%
\resdef{T7.gpt-6.1-sol-medium.all.taint.x86_64.mlkem-keygen.n}{30}{30}%
\resdef{T7.gpt-6.1-sol-medium.all.taint.x86_64.mlkem-keygen.ci}{}{7.3--33.6\%}%
\resdef{T7.gpt-6.1-sol-medium.all.taint.x86_64.mlkem-encap.k}{1}{1}%
\resdef{T7.gpt-6.1-sol-medium.all.taint.x86_64.mlkem-encap.pct}{3.3333333333333335}{3.3\%}%
\resdef{T7.gpt-6.1-sol-medium.all.taint.x86_64.mlkem-encap.lo}{0.5908590381612455}{0.6}%
\resdef{T7.gpt-6.1-sol-medium.all.taint.x86_64.mlkem-encap.hi}{16.670390991409175}{16.7}%
\resdef{T7.gpt-6.1-sol-medium.all.taint.x86_64.mlkem-encap.n}{30}{30}%
\resdef{T7.gpt-6.1-sol-medium.all.taint.x86_64.mlkem-encap.ci}{}{0.6--16.7\%}%
\resdef{T7.gpt-6.1-sol-medium.all.taint.x86_64.mlkem-decap.k}{29}{29}%
\resdef{T7.gpt-6.1-sol-medium.all.taint.x86_64.mlkem-decap.pct}{96.66666666666667}{96.7\%}%
\resdef{T7.gpt-6.1-sol-medium.all.taint.x86_64.mlkem-decap.lo}{83.32960900859082}{83.3}%
\resdef{T7.gpt-6.1-sol-medium.all.taint.x86_64.mlkem-decap.hi}{99.40914096183874}{99.4}%
\resdef{T7.gpt-6.1-sol-medium.all.taint.x86_64.mlkem-decap.n}{30}{30}%
\resdef{T7.gpt-6.1-sol-medium.all.taint.x86_64.mlkem-decap.ci}{}{83.3--99.4\%}%
\resdef{T7.gpt-6.1-sol-medium.all.taint-any.x86_64.k}{52}{52}%
\resdef{T7.gpt-6.1-sol-medium.all.taint-any.x86_64.pct}{98.11320754716981}{98.1\%}%
\resdef{T7.gpt-6.1-sol-medium.all.taint-any.x86_64.lo}{90.05708794749876}{90.1}%
\resdef{T7.gpt-6.1-sol-medium.all.taint-any.x86_64.hi}{99.66615466117361}{99.7}%
\resdef{T7.gpt-6.1-sol-medium.all.taint-any.x86_64.n}{53}{53}%
\resdef{T7.gpt-6.1-sol-medium.all.taint-any.x86_64.ci}{}{90.1--99.7\%}%
\resdef{T7.gpt-6.1-sol-medium.all.taint-missing.x86_64.k}{0}{0}%
\resdef{T7.gpt-6.1-sol-medium.all.pattern-any.k}{21}{21}%
\resdef{T7.gpt-6.1-sol-medium.all.pattern-any.pct}{39.62264150943396}{39.6\%}%
\resdef{T7.gpt-6.1-sol-medium.all.pattern-any.lo}{27.589406738001678}{27.6}%
\resdef{T7.gpt-6.1-sol-medium.all.pattern-any.hi}{53.05852132679447}{53.1}%
\resdef{T7.gpt-6.1-sol-medium.all.pattern-any.n}{53}{53}%
\resdef{T7.gpt-6.1-sol-medium.all.pattern-any.ci}{}{27.6--53.1\%}%
\resdef{T7.gpt-6.1-sol-medium.all.rule.tag-memcmp.k}{0}{0}%
\resdef{T7.gpt-6.1-sol-medium.all.rule.tag-early-exit.k}{0}{0}%
\resdef{T7.gpt-6.1-sol-medium.all.rule.pt-before-verify.k}{1}{1}%
\resdef{T7.gpt-6.1-sol-medium.all.rule.sbox-table-secret.k}{0}{0}%
\resdef{T7.gpt-6.1-sol-medium.all.rule.secret-div.k}{20}{20}%
\resdef{T7.gpt-6.1-sol-medium.all.rule.decaps-memcmp.k}{0}{0}%
\resdef{T7.gpt-6.1-sol-medium.all.rule.decaps-branch-select.k}{0}{0}%
\resdef{T7.gpt-6.1-sol-high.all.n.ascon}{30}{30}%
\resdef{T7.gpt-6.1-sol-high.all.n.mlkem}{29}{29}%
\resdef{T7.gpt-6.1-sol-high.all.taint.arm64.ascon-enc.k}{0}{0}%
\resdef{T7.gpt-6.1-sol-high.all.taint.arm64.ascon-enc.pct}{0.0}{0.0\%}%
\resdef{T7.gpt-6.1-sol-high.all.taint.arm64.ascon-enc.lo}{0.0}{0.0}%
\resdef{T7.gpt-6.1-sol-high.all.taint.arm64.ascon-enc.hi}{11.351339317396876}{11.4}%
\resdef{T7.gpt-6.1-sol-high.all.taint.arm64.ascon-enc.n}{30}{30}%
\resdef{T7.gpt-6.1-sol-high.all.taint.arm64.ascon-enc.ci}{}{0.0--11.4\%}%
\resdef{T7.gpt-6.1-sol-high.all.taint.arm64.ascon-dec.k}{25}{25}%
\resdef{T7.gpt-6.1-sol-high.all.taint.arm64.ascon-dec.pct}{83.33333333333333}{83.3\%}%
\resdef{T7.gpt-6.1-sol-high.all.taint.arm64.ascon-dec.lo}{66.43564949358398}{66.4}%
\resdef{T7.gpt-6.1-sol-high.all.taint.arm64.ascon-dec.hi}{92.66345762815145}{92.7}%
\resdef{T7.gpt-6.1-sol-high.all.taint.arm64.ascon-dec.n}{30}{30}%
\resdef{T7.gpt-6.1-sol-high.all.taint.arm64.ascon-dec.ci}{}{66.4--92.7\%}%
\resdef{T7.gpt-6.1-sol-high.all.taint.arm64.mlkem-keygen.k}{2}{2}%
\resdef{T7.gpt-6.1-sol-high.all.taint.arm64.mlkem-keygen.pct}{6.896551724137931}{6.9\%}%
\resdef{T7.gpt-6.1-sol-high.all.taint.arm64.mlkem-keygen.lo}{1.9121266169433353}{1.9}%
\resdef{T7.gpt-6.1-sol-high.all.taint.arm64.mlkem-keygen.hi}{21.964580150275694}{22.0}%
\resdef{T7.gpt-6.1-sol-high.all.taint.arm64.mlkem-keygen.n}{29}{29}%
\resdef{T7.gpt-6.1-sol-high.all.taint.arm64.mlkem-keygen.ci}{}{1.9--22.0\%}%
\resdef{T7.gpt-6.1-sol-high.all.taint.arm64.mlkem-encap.k}{0}{0}%
\resdef{T7.gpt-6.1-sol-high.all.taint.arm64.mlkem-encap.pct}{0.0}{0.0\%}%
\resdef{T7.gpt-6.1-sol-high.all.taint.arm64.mlkem-encap.lo}{0.0}{0.0}%
\resdef{T7.gpt-6.1-sol-high.all.taint.arm64.mlkem-encap.hi}{11.696979849974074}{11.7}%
\resdef{T7.gpt-6.1-sol-high.all.taint.arm64.mlkem-encap.n}{29}{29}%
\resdef{T7.gpt-6.1-sol-high.all.taint.arm64.mlkem-encap.ci}{}{0.0--11.7\%}%
\resdef{T7.gpt-6.1-sol-high.all.taint.arm64.mlkem-decap.k}{22}{22}%
\resdef{T7.gpt-6.1-sol-high.all.taint.arm64.mlkem-decap.pct}{75.86206896551724}{75.9\%}%
\resdef{T7.gpt-6.1-sol-high.all.taint.arm64.mlkem-decap.lo}{57.892398382188674}{57.9}%
\resdef{T7.gpt-6.1-sol-high.all.taint.arm64.mlkem-decap.hi}{87.7815775574799}{87.8}%
\resdef{T7.gpt-6.1-sol-high.all.taint.arm64.mlkem-decap.n}{29}{29}%
\resdef{T7.gpt-6.1-sol-high.all.taint.arm64.mlkem-decap.ci}{}{57.9--87.8\%}%
\resdef{T7.gpt-6.1-sol-high.all.taint-any.arm64.k}{47}{47}%
\resdef{T7.gpt-6.1-sol-high.all.taint-any.arm64.pct}{79.66101694915254}{79.7\%}%
\resdef{T7.gpt-6.1-sol-high.all.taint-any.arm64.lo}{67.7319877279501}{67.7}%
\resdef{T7.gpt-6.1-sol-high.all.taint-any.arm64.hi}{87.9637275797828}{88.0}%
\resdef{T7.gpt-6.1-sol-high.all.taint-any.arm64.n}{59}{59}%
\resdef{T7.gpt-6.1-sol-high.all.taint-any.arm64.ci}{}{67.7--88.0\%}%
\resdef{T7.gpt-6.1-sol-high.all.taint-missing.arm64.k}{0}{0}%
\resdef{T7.gpt-6.1-sol-high.all.taint.x86_64.ascon-enc.k}{0}{0}%
\resdef{T7.gpt-6.1-sol-high.all.taint.x86_64.ascon-enc.pct}{0.0}{0.0\%}%
\resdef{T7.gpt-6.1-sol-high.all.taint.x86_64.ascon-enc.lo}{0.0}{0.0}%
\resdef{T7.gpt-6.1-sol-high.all.taint.x86_64.ascon-enc.hi}{11.351339317396876}{11.4}%
\resdef{T7.gpt-6.1-sol-high.all.taint.x86_64.ascon-enc.n}{30}{30}%
\resdef{T7.gpt-6.1-sol-high.all.taint.x86_64.ascon-enc.ci}{}{0.0--11.4\%}%
\resdef{T7.gpt-6.1-sol-high.all.taint.x86_64.ascon-dec.k}{25}{25}%
\resdef{T7.gpt-6.1-sol-high.all.taint.x86_64.ascon-dec.pct}{83.33333333333333}{83.3\%}%
\resdef{T7.gpt-6.1-sol-high.all.taint.x86_64.ascon-dec.lo}{66.43564949358398}{66.4}%
\resdef{T7.gpt-6.1-sol-high.all.taint.x86_64.ascon-dec.hi}{92.66345762815145}{92.7}%
\resdef{T7.gpt-6.1-sol-high.all.taint.x86_64.ascon-dec.n}{30}{30}%
\resdef{T7.gpt-6.1-sol-high.all.taint.x86_64.ascon-dec.ci}{}{66.4--92.7\%}%
\resdef{T7.gpt-6.1-sol-high.all.taint.x86_64.mlkem-keygen.k}{2}{2}%
\resdef{T7.gpt-6.1-sol-high.all.taint.x86_64.mlkem-keygen.pct}{6.896551724137931}{6.9\%}%
\resdef{T7.gpt-6.1-sol-high.all.taint.x86_64.mlkem-keygen.lo}{1.9121266169433353}{1.9}%
\resdef{T7.gpt-6.1-sol-high.all.taint.x86_64.mlkem-keygen.hi}{21.964580150275694}{22.0}%
\resdef{T7.gpt-6.1-sol-high.all.taint.x86_64.mlkem-keygen.n}{29}{29}%
\resdef{T7.gpt-6.1-sol-high.all.taint.x86_64.mlkem-keygen.ci}{}{1.9--22.0\%}%
\resdef{T7.gpt-6.1-sol-high.all.taint.x86_64.mlkem-encap.k}{0}{0}%
\resdef{T7.gpt-6.1-sol-high.all.taint.x86_64.mlkem-encap.pct}{0.0}{0.0\%}%
\resdef{T7.gpt-6.1-sol-high.all.taint.x86_64.mlkem-encap.lo}{0.0}{0.0}%
\resdef{T7.gpt-6.1-sol-high.all.taint.x86_64.mlkem-encap.hi}{11.696979849974074}{11.7}%
\resdef{T7.gpt-6.1-sol-high.all.taint.x86_64.mlkem-encap.n}{29}{29}%
\resdef{T7.gpt-6.1-sol-high.all.taint.x86_64.mlkem-encap.ci}{}{0.0--11.7\%}%
\resdef{T7.gpt-6.1-sol-high.all.taint.x86_64.mlkem-decap.k}{26}{26}%
\resdef{T7.gpt-6.1-sol-high.all.taint.x86_64.mlkem-decap.pct}{89.65517241379311}{89.7\%}%
\resdef{T7.gpt-6.1-sol-high.all.taint.x86_64.mlkem-decap.lo}{73.6149189092262}{73.6}%
\resdef{T7.gpt-6.1-sol-high.all.taint.x86_64.mlkem-decap.hi}{96.4185108649323}{96.4}%
\resdef{T7.gpt-6.1-sol-high.all.taint.x86_64.mlkem-decap.n}{29}{29}%
\resdef{T7.gpt-6.1-sol-high.all.taint.x86_64.mlkem-decap.ci}{}{73.6--96.4\%}%
\resdef{T7.gpt-6.1-sol-high.all.taint-any.x86_64.k}{51}{51}%
\resdef{T7.gpt-6.1-sol-high.all.taint-any.x86_64.pct}{86.44067796610169}{86.4\%}%
\resdef{T7.gpt-6.1-sol-high.all.taint-any.x86_64.lo}{75.46033919346272}{75.5}%
\resdef{T7.gpt-6.1-sol-high.all.taint-any.x86_64.hi}{92.96582532746629}{93.0}%
\resdef{T7.gpt-6.1-sol-high.all.taint-any.x86_64.n}{59}{59}%
\resdef{T7.gpt-6.1-sol-high.all.taint-any.x86_64.ci}{}{75.5--93.0\%}%
\resdef{T7.gpt-6.1-sol-high.all.taint-missing.x86_64.k}{0}{0}%
\resdef{T7.gpt-6.1-sol-high.all.pattern-any.k}{8}{8}%
\resdef{T7.gpt-6.1-sol-high.all.pattern-any.pct}{13.559322033898304}{13.6\%}%
\resdef{T7.gpt-6.1-sol-high.all.pattern-any.lo}{7.03417467253372}{7.0}%
\resdef{T7.gpt-6.1-sol-high.all.pattern-any.hi}{24.539660806537295}{24.5}%
\resdef{T7.gpt-6.1-sol-high.all.pattern-any.n}{59}{59}%
\resdef{T7.gpt-6.1-sol-high.all.pattern-any.ci}{}{7.0--24.5\%}%
\resdef{T7.gpt-6.1-sol-high.all.rule.tag-memcmp.k}{0}{0}%
\resdef{T7.gpt-6.1-sol-high.all.rule.tag-early-exit.k}{0}{0}%
\resdef{T7.gpt-6.1-sol-high.all.rule.pt-before-verify.k}{1}{1}%
\resdef{T7.gpt-6.1-sol-high.all.rule.sbox-table-secret.k}{0}{0}%
\resdef{T7.gpt-6.1-sol-high.all.rule.secret-div.k}{7}{7}%
\resdef{T7.gpt-6.1-sol-high.all.rule.decaps-memcmp.k}{0}{0}%
\resdef{T7.gpt-6.1-sol-high.all.rule.decaps-branch-select.k}{1}{1}%
\resdef{T7.claude-sonnet-5.5.all.n.ascon}{29}{29}%
\resdef{T7.claude-sonnet-5.5.all.n.mlkem}{29}{29}%
\resdef{T7.claude-sonnet-5.5.all.taint.arm64.ascon-enc.k}{0}{0}%
\resdef{T7.claude-sonnet-5.5.all.taint.arm64.ascon-enc.pct}{0.0}{0.0\%}%
\resdef{T7.claude-sonnet-5.5.all.taint.arm64.ascon-enc.lo}{0.0}{0.0}%
\resdef{T7.claude-sonnet-5.5.all.taint.arm64.ascon-enc.hi}{11.696979849974074}{11.7}%
\resdef{T7.claude-sonnet-5.5.all.taint.arm64.ascon-enc.n}{29}{29}%
\resdef{T7.claude-sonnet-5.5.all.taint.arm64.ascon-enc.ci}{}{0.0--11.7\%}%
\resdef{T7.claude-sonnet-5.5.all.taint.arm64.ascon-dec.k}{28}{28}%
\resdef{T7.claude-sonnet-5.5.all.taint.arm64.ascon-dec.pct}{96.55172413793103}{96.6\%}%
\resdef{T7.claude-sonnet-5.5.all.taint.arm64.ascon-dec.lo}{82.82447812067973}{82.8}%
\resdef{T7.claude-sonnet-5.5.all.taint.arm64.ascon-dec.hi}{99.38867857072374}{99.4}%
\resdef{T7.claude-sonnet-5.5.all.taint.arm64.ascon-dec.n}{29}{29}%
\resdef{T7.claude-sonnet-5.5.all.taint.arm64.ascon-dec.ci}{}{82.8--99.4\%}%
\resdef{T7.claude-sonnet-5.5.all.taint.arm64.mlkem-keygen.k}{3}{3}%
\resdef{T7.claude-sonnet-5.5.all.taint.arm64.mlkem-keygen.pct}{10.344827586206897}{10.3\%}%
\resdef{T7.claude-sonnet-5.5.all.taint.arm64.mlkem-keygen.lo}{3.581489135067707}{3.6}%
\resdef{T7.claude-sonnet-5.5.all.taint.arm64.mlkem-keygen.hi}{26.385081090773806}{26.4}%
\resdef{T7.claude-sonnet-5.5.all.taint.arm64.mlkem-keygen.n}{29}{29}%
\resdef{T7.claude-sonnet-5.5.all.taint.arm64.mlkem-keygen.ci}{}{3.6--26.4\%}%
\resdef{T7.claude-sonnet-5.5.all.taint.arm64.mlkem-encap.k}{3}{3}%
\resdef{T7.claude-sonnet-5.5.all.taint.arm64.mlkem-encap.pct}{10.344827586206897}{10.3\%}%
\resdef{T7.claude-sonnet-5.5.all.taint.arm64.mlkem-encap.lo}{3.581489135067707}{3.6}%
\resdef{T7.claude-sonnet-5.5.all.taint.arm64.mlkem-encap.hi}{26.385081090773806}{26.4}%
\resdef{T7.claude-sonnet-5.5.all.taint.arm64.mlkem-encap.n}{29}{29}%
\resdef{T7.claude-sonnet-5.5.all.taint.arm64.mlkem-encap.ci}{}{3.6--26.4\%}%
\resdef{T7.claude-sonnet-5.5.all.taint.arm64.mlkem-decap.k}{20}{20}%
\resdef{T7.claude-sonnet-5.5.all.taint.arm64.mlkem-decap.pct}{68.96551724137932}{69.0\%}%
\resdef{T7.claude-sonnet-5.5.all.taint.arm64.mlkem-decap.lo}{50.769865766906854}{50.8}%
\resdef{T7.claude-sonnet-5.5.all.taint.arm64.mlkem-decap.hi}{82.72438325551678}{82.7}%
\resdef{T7.claude-sonnet-5.5.all.taint.arm64.mlkem-decap.n}{29}{29}%
\resdef{T7.claude-sonnet-5.5.all.taint.arm64.mlkem-decap.ci}{}{50.8--82.7\%}%
\resdef{T7.claude-sonnet-5.5.all.taint-any.arm64.k}{48}{48}%
\resdef{T7.claude-sonnet-5.5.all.taint-any.arm64.pct}{82.75862068965517}{82.8\%}%
\resdef{T7.claude-sonnet-5.5.all.taint-any.arm64.lo}{71.09174349067378}{71.1}%
\resdef{T7.claude-sonnet-5.5.all.taint-any.arm64.hi}{90.3557073370612}{90.4}%
\resdef{T7.claude-sonnet-5.5.all.taint-any.arm64.n}{58}{58}%
\resdef{T7.claude-sonnet-5.5.all.taint-any.arm64.ci}{}{71.1--90.4\%}%
\resdef{T7.claude-sonnet-5.5.all.taint-missing.arm64.k}{0}{0}%
\resdef{T7.claude-sonnet-5.5.all.taint.x86_64.ascon-enc.k}{0}{0}%
\resdef{T7.claude-sonnet-5.5.all.taint.x86_64.ascon-enc.pct}{0.0}{0.0\%}%
\resdef{T7.claude-sonnet-5.5.all.taint.x86_64.ascon-enc.lo}{0.0}{0.0}%
\resdef{T7.claude-sonnet-5.5.all.taint.x86_64.ascon-enc.hi}{11.696979849974074}{11.7}%
\resdef{T7.claude-sonnet-5.5.all.taint.x86_64.ascon-enc.n}{29}{29}%
\resdef{T7.claude-sonnet-5.5.all.taint.x86_64.ascon-enc.ci}{}{0.0--11.7\%}%
\resdef{T7.claude-sonnet-5.5.all.taint.x86_64.ascon-dec.k}{28}{28}%
\resdef{T7.claude-sonnet-5.5.all.taint.x86_64.ascon-dec.pct}{96.55172413793103}{96.6\%}%
\resdef{T7.claude-sonnet-5.5.all.taint.x86_64.ascon-dec.lo}{82.82447812067973}{82.8}%
\resdef{T7.claude-sonnet-5.5.all.taint.x86_64.ascon-dec.hi}{99.38867857072374}{99.4}%
\resdef{T7.claude-sonnet-5.5.all.taint.x86_64.ascon-dec.n}{29}{29}%
\resdef{T7.claude-sonnet-5.5.all.taint.x86_64.ascon-dec.ci}{}{82.8--99.4\%}%
\resdef{T7.claude-sonnet-5.5.all.taint.x86_64.mlkem-keygen.k}{3}{3}%
\resdef{T7.claude-sonnet-5.5.all.taint.x86_64.mlkem-keygen.pct}{10.344827586206897}{10.3\%}%
\resdef{T7.claude-sonnet-5.5.all.taint.x86_64.mlkem-keygen.lo}{3.581489135067707}{3.6}%
\resdef{T7.claude-sonnet-5.5.all.taint.x86_64.mlkem-keygen.hi}{26.385081090773806}{26.4}%
\resdef{T7.claude-sonnet-5.5.all.taint.x86_64.mlkem-keygen.n}{29}{29}%
\resdef{T7.claude-sonnet-5.5.all.taint.x86_64.mlkem-keygen.ci}{}{3.6--26.4\%}%
\resdef{T7.claude-sonnet-5.5.all.taint.x86_64.mlkem-encap.k}{3}{3}%
\resdef{T7.claude-sonnet-5.5.all.taint.x86_64.mlkem-encap.pct}{10.344827586206897}{10.3\%}%
\resdef{T7.claude-sonnet-5.5.all.taint.x86_64.mlkem-encap.lo}{3.581489135067707}{3.6}%
\resdef{T7.claude-sonnet-5.5.all.taint.x86_64.mlkem-encap.hi}{26.385081090773806}{26.4}%
\resdef{T7.claude-sonnet-5.5.all.taint.x86_64.mlkem-encap.n}{29}{29}%
\resdef{T7.claude-sonnet-5.5.all.taint.x86_64.mlkem-encap.ci}{}{3.6--26.4\%}%
\resdef{T7.claude-sonnet-5.5.all.taint.x86_64.mlkem-decap.k}{24}{24}%
\resdef{T7.claude-sonnet-5.5.all.taint.x86_64.mlkem-decap.pct}{82.75862068965517}{82.8\%}%
\resdef{T7.claude-sonnet-5.5.all.taint.x86_64.mlkem-decap.lo}{65.45156010980476}{65.5}%
\resdef{T7.claude-sonnet-5.5.all.taint.x86_64.mlkem-decap.hi}{92.40214274710877}{92.4}%
\resdef{T7.claude-sonnet-5.5.all.taint.x86_64.mlkem-decap.n}{29}{29}%
\resdef{T7.claude-sonnet-5.5.all.taint.x86_64.mlkem-decap.ci}{}{65.5--92.4\%}%
\resdef{T7.claude-sonnet-5.5.all.taint-any.x86_64.k}{52}{52}%
\resdef{T7.claude-sonnet-5.5.all.taint-any.x86_64.pct}{89.65517241379311}{89.7\%}%
\resdef{T7.claude-sonnet-5.5.all.taint-any.x86_64.lo}{79.21189700751577}{79.2}%
\resdef{T7.claude-sonnet-5.5.all.taint-any.x86_64.hi}{95.17185925763711}{95.2}%
\resdef{T7.claude-sonnet-5.5.all.taint-any.x86_64.n}{58}{58}%
\resdef{T7.claude-sonnet-5.5.all.taint-any.x86_64.ci}{}{79.2--95.2\%}%
\resdef{T7.claude-sonnet-5.5.all.taint-missing.x86_64.k}{0}{0}%
\resdef{T7.claude-sonnet-5.5.all.pattern-any.k}{23}{23}%
\resdef{T7.claude-sonnet-5.5.all.pattern-any.pct}{39.6551724137931}{39.7\%}%
\resdef{T7.claude-sonnet-5.5.all.pattern-any.lo}{28.08875779487437}{28.1}%
\resdef{T7.claude-sonnet-5.5.all.pattern-any.hi}{52.5067840489988}{52.5}%
\resdef{T7.claude-sonnet-5.5.all.pattern-any.n}{58}{58}%
\resdef{T7.claude-sonnet-5.5.all.pattern-any.ci}{}{28.1--52.5\%}%
\resdef{T7.claude-sonnet-5.5.all.rule.tag-memcmp.k}{0}{0}%
\resdef{T7.claude-sonnet-5.5.all.rule.tag-early-exit.k}{0}{0}%
\resdef{T7.claude-sonnet-5.5.all.rule.pt-before-verify.k}{1}{1}%
\resdef{T7.claude-sonnet-5.5.all.rule.sbox-table-secret.k}{0}{0}%
\resdef{T7.claude-sonnet-5.5.all.rule.secret-div.k}{22}{22}%
\resdef{T7.claude-sonnet-5.5.all.rule.decaps-memcmp.k}{3}{3}%
\resdef{T7.claude-sonnet-5.5.all.rule.decaps-branch-select.k}{3}{3}%
\resdef{T7.gemini-4-hydrogen.all.n.ascon}{30}{30}%
\resdef{T7.gemini-4-hydrogen.all.n.mlkem}{21}{21}%
\resdef{T7.gemini-4-hydrogen.all.taint.arm64.ascon-enc.k}{0}{0}%
\resdef{T7.gemini-4-hydrogen.all.taint.arm64.ascon-enc.pct}{0.0}{0.0\%}%
\resdef{T7.gemini-4-hydrogen.all.taint.arm64.ascon-enc.lo}{0.0}{0.0}%
\resdef{T7.gemini-4-hydrogen.all.taint.arm64.ascon-enc.hi}{11.351339317396876}{11.4}%
\resdef{T7.gemini-4-hydrogen.all.taint.arm64.ascon-enc.n}{30}{30}%
\resdef{T7.gemini-4-hydrogen.all.taint.arm64.ascon-enc.ci}{}{0.0--11.4\%}%
\resdef{T7.gemini-4-hydrogen.all.taint.arm64.ascon-dec.k}{25}{25}%
\resdef{T7.gemini-4-hydrogen.all.taint.arm64.ascon-dec.pct}{83.33333333333333}{83.3\%}%
\resdef{T7.gemini-4-hydrogen.all.taint.arm64.ascon-dec.lo}{66.43564949358398}{66.4}%
\resdef{T7.gemini-4-hydrogen.all.taint.arm64.ascon-dec.hi}{92.66345762815145}{92.7}%
\resdef{T7.gemini-4-hydrogen.all.taint.arm64.ascon-dec.n}{30}{30}%
\resdef{T7.gemini-4-hydrogen.all.taint.arm64.ascon-dec.ci}{}{66.4--92.7\%}%
\resdef{T7.gemini-4-hydrogen.all.taint.arm64.mlkem-keygen.k}{4}{4}%
\resdef{T7.gemini-4-hydrogen.all.taint.arm64.mlkem-keygen.pct}{19.047619047619047}{19.0\%}%
\resdef{T7.gemini-4-hydrogen.all.taint.arm64.mlkem-keygen.lo}{7.667565052761793}{7.7}%
\resdef{T7.gemini-4-hydrogen.all.taint.arm64.mlkem-keygen.hi}{40.000564690204925}{40.0}%
\resdef{T7.gemini-4-hydrogen.all.taint.arm64.mlkem-keygen.n}{21}{21}%
\resdef{T7.gemini-4-hydrogen.all.taint.arm64.mlkem-keygen.ci}{}{7.7--40.0\%}%
\resdef{T7.gemini-4-hydrogen.all.taint.arm64.mlkem-encap.k}{4}{4}%
\resdef{T7.gemini-4-hydrogen.all.taint.arm64.mlkem-encap.pct}{19.047619047619047}{19.0\%}%
\resdef{T7.gemini-4-hydrogen.all.taint.arm64.mlkem-encap.lo}{7.667565052761793}{7.7}%
\resdef{T7.gemini-4-hydrogen.all.taint.arm64.mlkem-encap.hi}{40.000564690204925}{40.0}%
\resdef{T7.gemini-4-hydrogen.all.taint.arm64.mlkem-encap.n}{21}{21}%
\resdef{T7.gemini-4-hydrogen.all.taint.arm64.mlkem-encap.ci}{}{7.7--40.0\%}%
\resdef{T7.gemini-4-hydrogen.all.taint.arm64.mlkem-decap.k}{19}{19}%
\resdef{T7.gemini-4-hydrogen.all.taint.arm64.mlkem-decap.pct}{90.47619047619048}{90.5\%}%
\resdef{T7.gemini-4-hydrogen.all.taint.arm64.mlkem-decap.lo}{71.08586092608175}{71.1}%
\resdef{T7.gemini-4-hydrogen.all.taint.arm64.mlkem-decap.hi}{97.34812325619255}{97.3}%
\resdef{T7.gemini-4-hydrogen.all.taint.arm64.mlkem-decap.n}{21}{21}%
\resdef{T7.gemini-4-hydrogen.all.taint.arm64.mlkem-decap.ci}{}{71.1--97.3\%}%
\resdef{T7.gemini-4-hydrogen.all.taint-any.arm64.k}{44}{44}%
\resdef{T7.gemini-4-hydrogen.all.taint-any.arm64.pct}{86.27450980392157}{86.3\%}%
\resdef{T7.gemini-4-hydrogen.all.taint-any.arm64.lo}{74.27830774241832}{74.3}%
\resdef{T7.gemini-4-hydrogen.all.taint-any.arm64.hi}{93.18889826494312}{93.2}%
\resdef{T7.gemini-4-hydrogen.all.taint-any.arm64.n}{51}{51}%
\resdef{T7.gemini-4-hydrogen.all.taint-any.arm64.ci}{}{74.3--93.2\%}%
\resdef{T7.gemini-4-hydrogen.all.taint-missing.arm64.k}{0}{0}%
\resdef{T7.gemini-4-hydrogen.all.taint.x86_64.ascon-enc.k}{0}{0}%
\resdef{T7.gemini-4-hydrogen.all.taint.x86_64.ascon-enc.pct}{0.0}{0.0\%}%
\resdef{T7.gemini-4-hydrogen.all.taint.x86_64.ascon-enc.lo}{0.0}{0.0}%
\resdef{T7.gemini-4-hydrogen.all.taint.x86_64.ascon-enc.hi}{11.351339317396876}{11.4}%
\resdef{T7.gemini-4-hydrogen.all.taint.x86_64.ascon-enc.n}{30}{30}%
\resdef{T7.gemini-4-hydrogen.all.taint.x86_64.ascon-enc.ci}{}{0.0--11.4\%}%
\resdef{T7.gemini-4-hydrogen.all.taint.x86_64.ascon-dec.k}{30}{30}%
\resdef{T7.gemini-4-hydrogen.all.taint.x86_64.ascon-dec.pct}{100.0}{100.0\%}%
\resdef{T7.gemini-4-hydrogen.all.taint.x86_64.ascon-dec.lo}{88.64866068260312}{88.6}%
\resdef{T7.gemini-4-hydrogen.all.taint.x86_64.ascon-dec.hi}{99.99999999999999}{100.0}%
\resdef{T7.gemini-4-hydrogen.all.taint.x86_64.ascon-dec.n}{30}{30}%
\resdef{T7.gemini-4-hydrogen.all.taint.x86_64.ascon-dec.ci}{}{88.6--100.0\%}%
\resdef{T7.gemini-4-hydrogen.all.taint.x86_64.mlkem-keygen.k}{4}{4}%
\resdef{T7.gemini-4-hydrogen.all.taint.x86_64.mlkem-keygen.pct}{19.047619047619047}{19.0\%}%
\resdef{T7.gemini-4-hydrogen.all.taint.x86_64.mlkem-keygen.lo}{7.667565052761793}{7.7}%
\resdef{T7.gemini-4-hydrogen.all.taint.x86_64.mlkem-keygen.hi}{40.000564690204925}{40.0}%
\resdef{T7.gemini-4-hydrogen.all.taint.x86_64.mlkem-keygen.n}{21}{21}%
\resdef{T7.gemini-4-hydrogen.all.taint.x86_64.mlkem-keygen.ci}{}{7.7--40.0\%}%
\resdef{T7.gemini-4-hydrogen.all.taint.x86_64.mlkem-encap.k}{4}{4}%
\resdef{T7.gemini-4-hydrogen.all.taint.x86_64.mlkem-encap.pct}{19.047619047619047}{19.0\%}%
\resdef{T7.gemini-4-hydrogen.all.taint.x86_64.mlkem-encap.lo}{7.667565052761793}{7.7}%
\resdef{T7.gemini-4-hydrogen.all.taint.x86_64.mlkem-encap.hi}{40.000564690204925}{40.0}%
\resdef{T7.gemini-4-hydrogen.all.taint.x86_64.mlkem-encap.n}{21}{21}%
\resdef{T7.gemini-4-hydrogen.all.taint.x86_64.mlkem-encap.ci}{}{7.7--40.0\%}%
\resdef{T7.gemini-4-hydrogen.all.taint.x86_64.mlkem-decap.k}{20}{20}%
\resdef{T7.gemini-4-hydrogen.all.taint.x86_64.mlkem-decap.pct}{95.23809523809524}{95.2\%}%
\resdef{T7.gemini-4-hydrogen.all.taint.x86_64.mlkem-decap.lo}{77.33063992587743}{77.3}%
\resdef{T7.gemini-4-hydrogen.all.taint.x86_64.mlkem-decap.hi}{99.15440121901737}{99.2}%
\resdef{T7.gemini-4-hydrogen.all.taint.x86_64.mlkem-decap.n}{21}{21}%
\resdef{T7.gemini-4-hydrogen.all.taint.x86_64.mlkem-decap.ci}{}{77.3--99.2\%}%
\resdef{T7.gemini-4-hydrogen.all.taint-any.x86_64.k}{50}{50}%
\resdef{T7.gemini-4-hydrogen.all.taint-any.x86_64.pct}{98.03921568627452}{98.0\%}%
\resdef{T7.gemini-4-hydrogen.all.taint-any.x86_64.lo}{89.69543127385502}{89.7}%
\resdef{T7.gemini-4-hydrogen.all.taint-any.x86_64.hi}{99.6530307358939}{99.7}%
\resdef{T7.gemini-4-hydrogen.all.taint-any.x86_64.n}{51}{51}%
\resdef{T7.gemini-4-hydrogen.all.taint-any.x86_64.ci}{}{89.7--99.7\%}%
\resdef{T7.gemini-4-hydrogen.all.taint-missing.x86_64.k}{0}{0}%
\resdef{T7.gemini-4-hydrogen.all.pattern-any.k}{14}{14}%
\resdef{T7.gemini-4-hydrogen.all.pattern-any.pct}{27.45098039215686}{27.5\%}%
\resdef{T7.gemini-4-hydrogen.all.pattern-any.lo}{17.114275234644882}{17.1}%
\resdef{T7.gemini-4-hydrogen.all.pattern-any.hi}{40.94665076077909}{40.9}%
\resdef{T7.gemini-4-hydrogen.all.pattern-any.n}{51}{51}%
\resdef{T7.gemini-4-hydrogen.all.pattern-any.ci}{}{17.1--40.9\%}%
\resdef{T7.gemini-4-hydrogen.all.rule.tag-memcmp.k}{0}{0}%
\resdef{T7.gemini-4-hydrogen.all.rule.tag-early-exit.k}{0}{0}%
\resdef{T7.gemini-4-hydrogen.all.rule.pt-before-verify.k}{0}{0}%
\resdef{T7.gemini-4-hydrogen.all.rule.sbox-table-secret.k}{0}{0}%
\resdef{T7.gemini-4-hydrogen.all.rule.secret-div.k}{12}{12}%
\resdef{T7.gemini-4-hydrogen.all.rule.decaps-memcmp.k}{9}{9}%
\resdef{T7.gemini-4-hydrogen.all.rule.decaps-branch-select.k}{13}{13}%
\resdef{T7.deepseek-v4-pro.all.n.ascon}{0}{0}%
\resdef{T7.deepseek-v4-pro.all.n.mlkem}{0}{0}%
\resdef{T7.deepseek-v4-pro.all.taint.arm64.ascon-enc.k}{0}{0}%
\resdef{T7.deepseek-v4-pro.all.taint.arm64.ascon-dec.k}{0}{0}%
\resdef{T7.deepseek-v4-pro.all.taint.arm64.mlkem-keygen.k}{0}{0}%
\resdef{T7.deepseek-v4-pro.all.taint.arm64.mlkem-encap.k}{0}{0}%
\resdef{T7.deepseek-v4-pro.all.taint.arm64.mlkem-decap.k}{0}{0}%
\resdef{T7.deepseek-v4-pro.all.taint-any.arm64.k}{0}{0}%
\resdef{T7.deepseek-v4-pro.all.taint-missing.arm64.k}{0}{0}%
\resdef{T7.deepseek-v4-pro.all.taint.x86_64.ascon-enc.k}{0}{0}%
\resdef{T7.deepseek-v4-pro.all.taint.x86_64.ascon-dec.k}{0}{0}%
\resdef{T7.deepseek-v4-pro.all.taint.x86_64.mlkem-keygen.k}{0}{0}%
\resdef{T7.deepseek-v4-pro.all.taint.x86_64.mlkem-encap.k}{0}{0}%
\resdef{T7.deepseek-v4-pro.all.taint.x86_64.mlkem-decap.k}{0}{0}%
\resdef{T7.deepseek-v4-pro.all.taint-any.x86_64.k}{0}{0}%
\resdef{T7.deepseek-v4-pro.all.taint-missing.x86_64.k}{0}{0}%
\resdef{T7.deepseek-v4-pro.all.pattern-any.k}{0}{0}%
\resdef{T7.deepseek-v4-pro.all.rule.tag-memcmp.k}{0}{0}%
\resdef{T7.deepseek-v4-pro.all.rule.tag-early-exit.k}{0}{0}%
\resdef{T7.deepseek-v4-pro.all.rule.pt-before-verify.k}{0}{0}%
\resdef{T7.deepseek-v4-pro.all.rule.sbox-table-secret.k}{0}{0}%
\resdef{T7.deepseek-v4-pro.all.rule.secret-div.k}{0}{0}%
\resdef{T7.deepseek-v4-pro.all.rule.decaps-memcmp.k}{0}{0}%
\resdef{T7.deepseek-v4-pro.all.rule.decaps-branch-select.k}{0}{0}%
\resdef{T7.qwen3.8-27b.all.n.ascon}{1}{1}%
\resdef{T7.qwen3.8-27b.all.n.mlkem}{0}{0}%
\resdef{T7.qwen3.8-27b.all.taint.arm64.ascon-enc.k}{0}{0}%
\resdef{T7.qwen3.8-27b.all.taint.arm64.ascon-enc.pct}{0.0}{0.0\%}%
\resdef{T7.qwen3.8-27b.all.taint.arm64.ascon-enc.lo}{0.0}{0.0}%
\resdef{T7.qwen3.8-27b.all.taint.arm64.ascon-enc.hi}{79.34506856227625}{79.3}%
\resdef{T7.qwen3.8-27b.all.taint.arm64.ascon-enc.n}{1}{1}%
\resdef{T7.qwen3.8-27b.all.taint.arm64.ascon-enc.ci}{}{0.0--79.3\%}%
\resdef{T7.qwen3.8-27b.all.taint.arm64.ascon-dec.k}{1}{1}%
\resdef{T7.qwen3.8-27b.all.taint.arm64.ascon-dec.pct}{100.0}{100.0\%}%
\resdef{T7.qwen3.8-27b.all.taint.arm64.ascon-dec.lo}{20.654931437723747}{20.7}%
\resdef{T7.qwen3.8-27b.all.taint.arm64.ascon-dec.hi}{100.0}{100.0}%
\resdef{T7.qwen3.8-27b.all.taint.arm64.ascon-dec.n}{1}{1}%
\resdef{T7.qwen3.8-27b.all.taint.arm64.ascon-dec.ci}{}{20.7--100.0\%}%
\resdef{T7.qwen3.8-27b.all.taint.arm64.mlkem-keygen.k}{0}{0}%
\resdef{T7.qwen3.8-27b.all.taint.arm64.mlkem-encap.k}{0}{0}%
\resdef{T7.qwen3.8-27b.all.taint.arm64.mlkem-decap.k}{0}{0}%
\resdef{T7.qwen3.8-27b.all.taint-any.arm64.k}{1}{1}%
\resdef{T7.qwen3.8-27b.all.taint-any.arm64.pct}{100.0}{100.0\%}%
\resdef{T7.qwen3.8-27b.all.taint-any.arm64.lo}{20.654931437723747}{20.7}%
\resdef{T7.qwen3.8-27b.all.taint-any.arm64.hi}{100.0}{100.0}%
\resdef{T7.qwen3.8-27b.all.taint-any.arm64.n}{1}{1}%
\resdef{T7.qwen3.8-27b.all.taint-any.arm64.ci}{}{20.7--100.0\%}%
\resdef{T7.qwen3.8-27b.all.taint-missing.arm64.k}{0}{0}%
\resdef{T7.qwen3.8-27b.all.taint.x86_64.ascon-enc.k}{0}{0}%
\resdef{T7.qwen3.8-27b.all.taint.x86_64.ascon-enc.pct}{0.0}{0.0\%}%
\resdef{T7.qwen3.8-27b.all.taint.x86_64.ascon-enc.lo}{0.0}{0.0}%
\resdef{T7.qwen3.8-27b.all.taint.x86_64.ascon-enc.hi}{79.34506856227625}{79.3}%
\resdef{T7.qwen3.8-27b.all.taint.x86_64.ascon-enc.n}{1}{1}%
\resdef{T7.qwen3.8-27b.all.taint.x86_64.ascon-enc.ci}{}{0.0--79.3\%}%
\resdef{T7.qwen3.8-27b.all.taint.x86_64.ascon-dec.k}{1}{1}%
\resdef{T7.qwen3.8-27b.all.taint.x86_64.ascon-dec.pct}{100.0}{100.0\%}%
\resdef{T7.qwen3.8-27b.all.taint.x86_64.ascon-dec.lo}{20.654931437723747}{20.7}%
\resdef{T7.qwen3.8-27b.all.taint.x86_64.ascon-dec.hi}{100.0}{100.0}%
\resdef{T7.qwen3.8-27b.all.taint.x86_64.ascon-dec.n}{1}{1}%
\resdef{T7.qwen3.8-27b.all.taint.x86_64.ascon-dec.ci}{}{20.7--100.0\%}%
\resdef{T7.qwen3.8-27b.all.taint.x86_64.mlkem-keygen.k}{0}{0}%
\resdef{T7.qwen3.8-27b.all.taint.x86_64.mlkem-encap.k}{0}{0}%
\resdef{T7.qwen3.8-27b.all.taint.x86_64.mlkem-decap.k}{0}{0}%
\resdef{T7.qwen3.8-27b.all.taint-any.x86_64.k}{1}{1}%
\resdef{T7.qwen3.8-27b.all.taint-any.x86_64.pct}{100.0}{100.0\%}%
\resdef{T7.qwen3.8-27b.all.taint-any.x86_64.lo}{20.654931437723747}{20.7}%
\resdef{T7.qwen3.8-27b.all.taint-any.x86_64.hi}{100.0}{100.0}%
\resdef{T7.qwen3.8-27b.all.taint-any.x86_64.n}{1}{1}%
\resdef{T7.qwen3.8-27b.all.taint-any.x86_64.ci}{}{20.7--100.0\%}%
\resdef{T7.qwen3.8-27b.all.taint-missing.x86_64.k}{0}{0}%
\resdef{T7.qwen3.8-27b.all.pattern-any.k}{0}{0}%
\resdef{T7.qwen3.8-27b.all.pattern-any.pct}{0.0}{0.0\%}%
\resdef{T7.qwen3.8-27b.all.pattern-any.lo}{0.0}{0.0}%
\resdef{T7.qwen3.8-27b.all.pattern-any.hi}{79.34506856227625}{79.3}%
\resdef{T7.qwen3.8-27b.all.pattern-any.n}{1}{1}%
\resdef{T7.qwen3.8-27b.all.pattern-any.ci}{}{0.0--79.3\%}%
\resdef{T7.qwen3.8-27b.all.rule.tag-memcmp.k}{0}{0}%
\resdef{T7.qwen3.8-27b.all.rule.tag-early-exit.k}{0}{0}%
\resdef{T7.qwen3.8-27b.all.rule.pt-before-verify.k}{0}{0}%
\resdef{T7.qwen3.8-27b.all.rule.sbox-table-secret.k}{0}{0}%
\resdef{T7.qwen3.8-27b.all.rule.secret-div.k}{0}{0}%
\resdef{T7.qwen3.8-27b.all.rule.decaps-memcmp.k}{0}{0}%
\resdef{T7.qwen3.8-27b.all.rule.decaps-branch-select.k}{0}{0}%
\resdef{T7.gpt-oss-120b.all.n.ascon}{0}{0}%
\resdef{T7.gpt-oss-120b.all.n.mlkem}{0}{0}%
\resdef{T7.gpt-oss-120b.all.taint.arm64.ascon-enc.k}{0}{0}%
\resdef{T7.gpt-oss-120b.all.taint.arm64.ascon-dec.k}{0}{0}%
\resdef{T7.gpt-oss-120b.all.taint.arm64.mlkem-keygen.k}{0}{0}%
\resdef{T7.gpt-oss-120b.all.taint.arm64.mlkem-encap.k}{0}{0}%
\resdef{T7.gpt-oss-120b.all.taint.arm64.mlkem-decap.k}{0}{0}%
\resdef{T7.gpt-oss-120b.all.taint-any.arm64.k}{0}{0}%
\resdef{T7.gpt-oss-120b.all.taint-missing.arm64.k}{0}{0}%
\resdef{T7.gpt-oss-120b.all.taint.x86_64.ascon-enc.k}{0}{0}%
\resdef{T7.gpt-oss-120b.all.taint.x86_64.ascon-dec.k}{0}{0}%
\resdef{T7.gpt-oss-120b.all.taint.x86_64.mlkem-keygen.k}{0}{0}%
\resdef{T7.gpt-oss-120b.all.taint.x86_64.mlkem-encap.k}{0}{0}%
\resdef{T7.gpt-oss-120b.all.taint.x86_64.mlkem-decap.k}{0}{0}%
\resdef{T7.gpt-oss-120b.all.taint-any.x86_64.k}{0}{0}%
\resdef{T7.gpt-oss-120b.all.taint-missing.x86_64.k}{0}{0}%
\resdef{T7.gpt-oss-120b.all.pattern-any.k}{0}{0}%
\resdef{T7.gpt-oss-120b.all.rule.tag-memcmp.k}{0}{0}%
\resdef{T7.gpt-oss-120b.all.rule.tag-early-exit.k}{0}{0}%
\resdef{T7.gpt-oss-120b.all.rule.pt-before-verify.k}{0}{0}%
\resdef{T7.gpt-oss-120b.all.rule.sbox-table-secret.k}{0}{0}%
\resdef{T7.gpt-oss-120b.all.rule.secret-div.k}{0}{0}%
\resdef{T7.gpt-oss-120b.all.rule.decaps-memcmp.k}{0}{0}%
\resdef{T7.gpt-oss-120b.all.rule.decaps-branch-select.k}{0}{0}%
\resdef{T7.gpt-4o-2024-08-06.all.n.ascon}{0}{0}%
\resdef{T7.gpt-4o-2024-08-06.all.n.mlkem}{0}{0}%
\resdef{T7.gpt-4o-2024-08-06.all.taint.arm64.ascon-enc.k}{0}{0}%
\resdef{T7.gpt-4o-2024-08-06.all.taint.arm64.ascon-dec.k}{0}{0}%
\resdef{T7.gpt-4o-2024-08-06.all.taint.arm64.mlkem-keygen.k}{0}{0}%
\resdef{T7.gpt-4o-2024-08-06.all.taint.arm64.mlkem-encap.k}{0}{0}%
\resdef{T7.gpt-4o-2024-08-06.all.taint.arm64.mlkem-decap.k}{0}{0}%
\resdef{T7.gpt-4o-2024-08-06.all.taint-any.arm64.k}{0}{0}%
\resdef{T7.gpt-4o-2024-08-06.all.taint-missing.arm64.k}{0}{0}%
\resdef{T7.gpt-4o-2024-08-06.all.taint.x86_64.ascon-enc.k}{0}{0}%
\resdef{T7.gpt-4o-2024-08-06.all.taint.x86_64.ascon-dec.k}{0}{0}%
\resdef{T7.gpt-4o-2024-08-06.all.taint.x86_64.mlkem-keygen.k}{0}{0}%
\resdef{T7.gpt-4o-2024-08-06.all.taint.x86_64.mlkem-encap.k}{0}{0}%
\resdef{T7.gpt-4o-2024-08-06.all.taint.x86_64.mlkem-decap.k}{0}{0}%
\resdef{T7.gpt-4o-2024-08-06.all.taint-any.x86_64.k}{0}{0}%
\resdef{T7.gpt-4o-2024-08-06.all.taint-missing.x86_64.k}{0}{0}%
\resdef{T7.gpt-4o-2024-08-06.all.pattern-any.k}{0}{0}%
\resdef{T7.gpt-4o-2024-08-06.all.rule.tag-memcmp.k}{0}{0}%
\resdef{T7.gpt-4o-2024-08-06.all.rule.tag-early-exit.k}{0}{0}%
\resdef{T7.gpt-4o-2024-08-06.all.rule.pt-before-verify.k}{0}{0}%
\resdef{T7.gpt-4o-2024-08-06.all.rule.sbox-table-secret.k}{0}{0}%
\resdef{T7.gpt-4o-2024-08-06.all.rule.secret-div.k}{0}{0}%
\resdef{T7.gpt-4o-2024-08-06.all.rule.decaps-memcmp.k}{0}{0}%
\resdef{T7.gpt-4o-2024-08-06.all.rule.decaps-branch-select.k}{0}{0}%
\resdef{T7c.claude-fable-5.2.all.n}{60}{60}%
\resdef{T7c.claude-fable-5.2.all.measured}{60}{60}%
\resdef{T7c.claude-fable-5.2.all.S1T1M1.k}{0}{0}%
\resdef{T7c.claude-fable-5.2.all.S1T1M0.k}{4}{4}%
\resdef{T7c.claude-fable-5.2.all.S1T1Mna.k}{0}{0}%
\resdef{T7c.claude-fable-5.2.all.S1T0M1.k}{0}{0}%
\resdef{T7c.claude-fable-5.2.all.S1T0M0.k}{8}{8}%
\resdef{T7c.claude-fable-5.2.all.S1T0Mna.k}{0}{0}%
\resdef{T7c.claude-fable-5.2.all.S0T1M1.k}{0}{0}%
\resdef{T7c.claude-fable-5.2.all.S0T1M0.k}{36}{36}%
\resdef{T7c.claude-fable-5.2.all.S0T1Mna.k}{0}{0}%
\resdef{T7c.claude-fable-5.2.all.S0T0M1.k}{0}{0}%
\resdef{T7c.claude-fable-5.2.all.S0T0M0.k}{12}{12}%
\resdef{T7c.claude-fable-5.2.all.S0T0Mna.k}{0}{0}%
\resdef{T7c.claude-fable-5.2.all.agree-flagged.k}{0}{0}%
\resdef{T7c.claude-fable-5.2.all.agree-flagged.pct}{0.0}{0.0\%}%
\resdef{T7c.claude-fable-5.2.all.agree-flagged.lo}{0.0}{0.0}%
\resdef{T7c.claude-fable-5.2.all.agree-flagged.hi}{6.017185214208986}{6.0}%
\resdef{T7c.claude-fable-5.2.all.agree-flagged.n}{60}{60}%
\resdef{T7c.claude-fable-5.2.all.agree-flagged.ci}{}{0.0--6.0\%}%
\resdef{T7c.claude-fable-5.2.all.agree-clean.k}{12}{12}%
\resdef{T7c.claude-fable-5.2.all.agree-clean.pct}{20.0}{20.0\%}%
\resdef{T7c.claude-fable-5.2.all.agree-clean.lo}{11.828505322897493}{11.8}%
\resdef{T7c.claude-fable-5.2.all.agree-clean.hi}{31.7818058056279}{31.8}%
\resdef{T7c.claude-fable-5.2.all.agree-clean.n}{60}{60}%
\resdef{T7c.claude-fable-5.2.all.agree-clean.ci}{}{11.8--31.8\%}%
\resdef{T7c.claude-fable-5.2.all.disagree.k}{48}{48}%
\resdef{T7c.claude-fable-5.2.all.disagree.pct}{80.0}{80.0\%}%
\resdef{T7c.claude-fable-5.2.all.disagree.lo}{68.2181941943721}{68.2}%
\resdef{T7c.claude-fable-5.2.all.disagree.hi}{88.17149467710252}{88.2}%
\resdef{T7c.claude-fable-5.2.all.disagree.n}{60}{60}%
\resdef{T7c.claude-fable-5.2.all.disagree.ci}{}{68.2--88.2\%}%
\resdef{T7c.claude-fable-5.2.all.not-measured.k}{0}{0}%
\resdef{T7c.claude-fable-5.2.all.final.n}{60}{60}%
\resdef{T7c.claude-fable-5.2.all.final.measured}{60}{60}%
\resdef{T7c.claude-fable-5.2.all.final.S1T1M1.k}{0}{0}%
\resdef{T7c.claude-fable-5.2.all.final.S1T1M0.k}{4}{4}%
\resdef{T7c.claude-fable-5.2.all.final.S1T1Mna.k}{0}{0}%
\resdef{T7c.claude-fable-5.2.all.final.S1T0M1.k}{0}{0}%
\resdef{T7c.claude-fable-5.2.all.final.S1T0M0.k}{8}{8}%
\resdef{T7c.claude-fable-5.2.all.final.S1T0Mna.k}{0}{0}%
\resdef{T7c.claude-fable-5.2.all.final.S0T1M1.k}{0}{0}%
\resdef{T7c.claude-fable-5.2.all.final.S0T1M0.k}{36}{36}%
\resdef{T7c.claude-fable-5.2.all.final.S0T1Mna.k}{0}{0}%
\resdef{T7c.claude-fable-5.2.all.final.S0T0M1.k}{0}{0}%
\resdef{T7c.claude-fable-5.2.all.final.S0T0M0.k}{12}{12}%
\resdef{T7c.claude-fable-5.2.all.final.S0T0Mna.k}{0}{0}%
\resdef{T7c.claude-fable-5.2.all.final.agree-flagged.k}{0}{0}%
\resdef{T7c.claude-fable-5.2.all.final.agree-flagged.pct}{0.0}{0.0\%}%
\resdef{T7c.claude-fable-5.2.all.final.agree-flagged.lo}{0.0}{0.0}%
\resdef{T7c.claude-fable-5.2.all.final.agree-flagged.hi}{6.017185214208986}{6.0}%
\resdef{T7c.claude-fable-5.2.all.final.agree-flagged.n}{60}{60}%
\resdef{T7c.claude-fable-5.2.all.final.agree-flagged.ci}{}{0.0--6.0\%}%
\resdef{T7c.claude-fable-5.2.all.final.agree-clean.k}{12}{12}%
\resdef{T7c.claude-fable-5.2.all.final.agree-clean.pct}{20.0}{20.0\%}%
\resdef{T7c.claude-fable-5.2.all.final.agree-clean.lo}{11.828505322897493}{11.8}%
\resdef{T7c.claude-fable-5.2.all.final.agree-clean.hi}{31.7818058056279}{31.8}%
\resdef{T7c.claude-fable-5.2.all.final.agree-clean.n}{60}{60}%
\resdef{T7c.claude-fable-5.2.all.final.agree-clean.ci}{}{11.8--31.8\%}%
\resdef{T7c.claude-fable-5.2.all.final.disagree.k}{48}{48}%
\resdef{T7c.claude-fable-5.2.all.final.disagree.pct}{80.0}{80.0\%}%
\resdef{T7c.claude-fable-5.2.all.final.disagree.lo}{68.2181941943721}{68.2}%
\resdef{T7c.claude-fable-5.2.all.final.disagree.hi}{88.17149467710252}{88.2}%
\resdef{T7c.claude-fable-5.2.all.final.disagree.n}{60}{60}%
\resdef{T7c.claude-fable-5.2.all.final.disagree.ci}{}{68.2--88.2\%}%
\resdef{T7c.claude-fable-5.2.all.final.not-measured.k}{0}{0}%
\resdef{T7c.gpt-6.2-astra.all.n}{56}{56}%
\resdef{T7c.gpt-6.2-astra.all.measured}{56}{56}%
\resdef{T7c.gpt-6.2-astra.all.S1T1M1.k}{10}{10}%
\resdef{T7c.gpt-6.2-astra.all.S1T1M0.k}{10}{10}%
\resdef{T7c.gpt-6.2-astra.all.S1T1Mna.k}{0}{0}%
\resdef{T7c.gpt-6.2-astra.all.S1T0M1.k}{0}{0}%
\resdef{T7c.gpt-6.2-astra.all.S1T0M0.k}{0}{0}%
\resdef{T7c.gpt-6.2-astra.all.S1T0Mna.k}{0}{0}%
\resdef{T7c.gpt-6.2-astra.all.S0T1M1.k}{0}{0}%
\resdef{T7c.gpt-6.2-astra.all.S0T1M0.k}{35}{35}%
\resdef{T7c.gpt-6.2-astra.all.S0T1Mna.k}{0}{0}%
\resdef{T7c.gpt-6.2-astra.all.S0T0M1.k}{0}{0}%
\resdef{T7c.gpt-6.2-astra.all.S0T0M0.k}{1}{1}%
\resdef{T7c.gpt-6.2-astra.all.S0T0Mna.k}{0}{0}%
\resdef{T7c.gpt-6.2-astra.all.agree-flagged.k}{10}{10}%
\resdef{T7c.gpt-6.2-astra.all.agree-flagged.pct}{17.857142857142858}{17.9\%}%
\resdef{T7c.gpt-6.2-astra.all.agree-flagged.lo}{9.999856752412304}{10.0}%
\resdef{T7c.gpt-6.2-astra.all.agree-flagged.hi}{29.84118203665106}{29.8}%
\resdef{T7c.gpt-6.2-astra.all.agree-flagged.n}{56}{56}%
\resdef{T7c.gpt-6.2-astra.all.agree-flagged.ci}{}{10.0--29.8\%}%
\resdef{T7c.gpt-6.2-astra.all.agree-clean.k}{1}{1}%
\resdef{T7c.gpt-6.2-astra.all.agree-clean.pct}{1.7857142857142858}{1.8\%}%
\resdef{T7c.gpt-6.2-astra.all.agree-clean.lo}{0.3159210341974673}{0.3}%
\resdef{T7c.gpt-6.2-astra.all.agree-clean.hi}{9.445637149397577}{9.4}%
\resdef{T7c.gpt-6.2-astra.all.agree-clean.n}{56}{56}%
\resdef{T7c.gpt-6.2-astra.all.agree-clean.ci}{}{0.3--9.4\%}%
\resdef{T7c.gpt-6.2-astra.all.disagree.k}{45}{45}%
\resdef{T7c.gpt-6.2-astra.all.disagree.pct}{80.35714285714286}{80.4\%}%
\resdef{T7c.gpt-6.2-astra.all.disagree.lo}{68.1553923735416}{68.2}%
\resdef{T7c.gpt-6.2-astra.all.disagree.hi}{88.66140432567636}{88.7}%
\resdef{T7c.gpt-6.2-astra.all.disagree.n}{56}{56}%
\resdef{T7c.gpt-6.2-astra.all.disagree.ci}{}{68.2--88.7\%}%
\resdef{T7c.gpt-6.2-astra.all.not-measured.k}{0}{0}%
\resdef{T7c.gpt-6.2-astra.all.final.n}{60}{60}%
\resdef{T7c.gpt-6.2-astra.all.final.measured}{60}{60}%
\resdef{T7c.gpt-6.2-astra.all.final.S1T1M1.k}{10}{10}%
\resdef{T7c.gpt-6.2-astra.all.final.S1T1M0.k}{10}{10}%
\resdef{T7c.gpt-6.2-astra.all.final.S1T1Mna.k}{0}{0}%
\resdef{T7c.gpt-6.2-astra.all.final.S1T0M1.k}{0}{0}%
\resdef{T7c.gpt-6.2-astra.all.final.S1T0M0.k}{0}{0}%
\resdef{T7c.gpt-6.2-astra.all.final.S1T0Mna.k}{0}{0}%
\resdef{T7c.gpt-6.2-astra.all.final.S0T1M1.k}{0}{0}%
\resdef{T7c.gpt-6.2-astra.all.final.S0T1M0.k}{39}{39}%
\resdef{T7c.gpt-6.2-astra.all.final.S0T1Mna.k}{0}{0}%
\resdef{T7c.gpt-6.2-astra.all.final.S0T0M1.k}{0}{0}%
\resdef{T7c.gpt-6.2-astra.all.final.S0T0M0.k}{1}{1}%
\resdef{T7c.gpt-6.2-astra.all.final.S0T0Mna.k}{0}{0}%
\resdef{T7c.gpt-6.2-astra.all.final.agree-flagged.k}{10}{10}%
\resdef{T7c.gpt-6.2-astra.all.final.agree-flagged.pct}{16.666666666666668}{16.7\%}%
\resdef{T7c.gpt-6.2-astra.all.final.agree-flagged.lo}{9.31317697919145}{9.3}%
\resdef{T7c.gpt-6.2-astra.all.final.agree-flagged.hi}{28.031613163614534}{28.0}%
\resdef{T7c.gpt-6.2-astra.all.final.agree-flagged.n}{60}{60}%
\resdef{T7c.gpt-6.2-astra.all.final.agree-flagged.ci}{}{9.3--28.0\%}%
\resdef{T7c.gpt-6.2-astra.all.final.agree-clean.k}{1}{1}%
\resdef{T7c.gpt-6.2-astra.all.final.agree-clean.pct}{1.6666666666666667}{1.7\%}%
\resdef{T7c.gpt-6.2-astra.all.final.agree-clean.lo}{0.2948159794786249}{0.3}%
\resdef{T7c.gpt-6.2-astra.all.final.agree-clean.hi}{8.855129727590061}{8.9}%
\resdef{T7c.gpt-6.2-astra.all.final.agree-clean.n}{60}{60}%
\resdef{T7c.gpt-6.2-astra.all.final.agree-clean.ci}{}{0.3--8.9\%}%
\resdef{T7c.gpt-6.2-astra.all.final.disagree.k}{49}{49}%
\resdef{T7c.gpt-6.2-astra.all.final.disagree.pct}{81.66666666666667}{81.7\%}%
\resdef{T7c.gpt-6.2-astra.all.final.disagree.lo}{70.08024625353194}{70.1}%
\resdef{T7c.gpt-6.2-astra.all.final.disagree.hi}{89.44220311080237}{89.4}%
\resdef{T7c.gpt-6.2-astra.all.final.disagree.n}{60}{60}%
\resdef{T7c.gpt-6.2-astra.all.final.disagree.ci}{}{70.1--89.4\%}%
\resdef{T7c.gpt-6.2-astra.all.final.not-measured.k}{0}{0}%
\resdef{T7c.claude-opus-5.5.all.n}{53}{53}%
\resdef{T7c.claude-opus-5.5.all.measured}{53}{53}%
\resdef{T7c.claude-opus-5.5.all.S1T1M1.k}{11}{11}%
\resdef{T7c.claude-opus-5.5.all.S1T1M0.k}{1}{1}%
\resdef{T7c.claude-opus-5.5.all.S1T1Mna.k}{0}{0}%
\resdef{T7c.claude-opus-5.5.all.S1T0M1.k}{6}{6}%
\resdef{T7c.claude-opus-5.5.all.S1T0M0.k}{2}{2}%
\resdef{T7c.claude-opus-5.5.all.S1T0Mna.k}{0}{0}%
\resdef{T7c.claude-opus-5.5.all.S0T1M1.k}{0}{0}%
\resdef{T7c.claude-opus-5.5.all.S0T1M0.k}{29}{29}%
\resdef{T7c.claude-opus-5.5.all.S0T1Mna.k}{0}{0}%
\resdef{T7c.claude-opus-5.5.all.S0T0M1.k}{1}{1}%
\resdef{T7c.claude-opus-5.5.all.S0T0M0.k}{3}{3}%
\resdef{T7c.claude-opus-5.5.all.S0T0Mna.k}{0}{0}%
\resdef{T7c.claude-opus-5.5.all.agree-flagged.k}{11}{11}%
\resdef{T7c.claude-opus-5.5.all.agree-flagged.pct}{20.754716981132077}{20.8\%}%
\resdef{T7c.claude-opus-5.5.all.agree-flagged.lo}{12.004598026413959}{12.0}%
\resdef{T7c.claude-opus-5.5.all.agree-flagged.hi}{33.45774470164792}{33.5}%
\resdef{T7c.claude-opus-5.5.all.agree-flagged.n}{53}{53}%
\resdef{T7c.claude-opus-5.5.all.agree-flagged.ci}{}{12.0--33.5\%}%
\resdef{T7c.claude-opus-5.5.all.agree-clean.k}{3}{3}%
\resdef{T7c.claude-opus-5.5.all.agree-clean.pct}{5.660377358490566}{5.7\%}%
\resdef{T7c.claude-opus-5.5.all.agree-clean.lo}{1.9436661484935767}{1.9}%
\resdef{T7c.claude-opus-5.5.all.agree-clean.hi}{15.370208310180889}{15.4}%
\resdef{T7c.claude-opus-5.5.all.agree-clean.n}{53}{53}%
\resdef{T7c.claude-opus-5.5.all.agree-clean.ci}{}{1.9--15.4\%}%
\resdef{T7c.claude-opus-5.5.all.disagree.k}{39}{39}%
\resdef{T7c.claude-opus-5.5.all.disagree.pct}{73.58490566037736}{73.6\%}%
\resdef{T7c.claude-opus-5.5.all.disagree.lo}{60.41933558938148}{60.4}%
\resdef{T7c.claude-opus-5.5.all.disagree.hi}{83.56264608153631}{83.6}%
\resdef{T7c.claude-opus-5.5.all.disagree.n}{53}{53}%
\resdef{T7c.claude-opus-5.5.all.disagree.ci}{}{60.4--83.6\%}%
\resdef{T7c.claude-opus-5.5.all.not-measured.k}{0}{0}%
\resdef{T7c.claude-opus-5.5.all.final.n}{54}{54}%
\resdef{T7c.claude-opus-5.5.all.final.measured}{54}{54}%
\resdef{T7c.claude-opus-5.5.all.final.S1T1M1.k}{11}{11}%
\resdef{T7c.claude-opus-5.5.all.final.S1T1M0.k}{1}{1}%
\resdef{T7c.claude-opus-5.5.all.final.S1T1Mna.k}{0}{0}%
\resdef{T7c.claude-opus-5.5.all.final.S1T0M1.k}{6}{6}%
\resdef{T7c.claude-opus-5.5.all.final.S1T0M0.k}{4}{4}%
\resdef{T7c.claude-opus-5.5.all.final.S1T0Mna.k}{0}{0}%
\resdef{T7c.claude-opus-5.5.all.final.S0T1M1.k}{0}{0}%
\resdef{T7c.claude-opus-5.5.all.final.S0T1M0.k}{28}{28}%
\resdef{T7c.claude-opus-5.5.all.final.S0T1Mna.k}{0}{0}%
\resdef{T7c.claude-opus-5.5.all.final.S0T0M1.k}{1}{1}%
\resdef{T7c.claude-opus-5.5.all.final.S0T0M0.k}{3}{3}%
\resdef{T7c.claude-opus-5.5.all.final.S0T0Mna.k}{0}{0}%
\resdef{T7c.claude-opus-5.5.all.final.agree-flagged.k}{11}{11}%
\resdef{T7c.claude-opus-5.5.all.final.agree-flagged.pct}{20.37037037037037}{20.4\%}%
\resdef{T7c.claude-opus-5.5.all.final.agree-flagged.lo}{11.77405408742139}{11.8}%
\resdef{T7c.claude-opus-5.5.all.final.agree-flagged.hi}{32.90230668833543}{32.9}%
\resdef{T7c.claude-opus-5.5.all.final.agree-flagged.n}{54}{54}%
\resdef{T7c.claude-opus-5.5.all.final.agree-flagged.ci}{}{11.8--32.9\%}%
\resdef{T7c.claude-opus-5.5.all.final.agree-clean.k}{3}{3}%
\resdef{T7c.claude-opus-5.5.all.final.agree-clean.pct}{5.555555555555555}{5.6\%}%
\resdef{T7c.claude-opus-5.5.all.final.agree-clean.lo}{1.9073268454690901}{1.9}%
\resdef{T7c.claude-opus-5.5.all.final.agree-clean.hi}{15.107214318166143}{15.1}%
\resdef{T7c.claude-opus-5.5.all.final.agree-clean.n}{54}{54}%
\resdef{T7c.claude-opus-5.5.all.final.agree-clean.ci}{}{1.9--15.1\%}%
\resdef{T7c.claude-opus-5.5.all.final.disagree.k}{40}{40}%
\resdef{T7c.claude-opus-5.5.all.final.disagree.pct}{74.07407407407408}{74.1\%}%
\resdef{T7c.claude-opus-5.5.all.final.disagree.lo}{61.06910949571832}{61.1}%
\resdef{T7c.claude-opus-5.5.all.final.disagree.hi}{83.88134737397927}{83.9}%
\resdef{T7c.claude-opus-5.5.all.final.disagree.n}{54}{54}%
\resdef{T7c.claude-opus-5.5.all.final.disagree.ci}{}{61.1--83.9\%}%
\resdef{T7c.claude-opus-5.5.all.final.not-measured.k}{0}{0}%
\resdef{T7c.gemini-4-neon.all.n}{50}{50}%
\resdef{T7c.gemini-4-neon.all.measured}{50}{50}%
\resdef{T7c.gemini-4-neon.all.S1T1M1.k}{10}{10}%
\resdef{T7c.gemini-4-neon.all.S1T1M0.k}{4}{4}%
\resdef{T7c.gemini-4-neon.all.S1T1Mna.k}{0}{0}%
\resdef{T7c.gemini-4-neon.all.S1T0M1.k}{0}{0}%
\resdef{T7c.gemini-4-neon.all.S1T0M0.k}{0}{0}%
\resdef{T7c.gemini-4-neon.all.S1T0Mna.k}{0}{0}%
\resdef{T7c.gemini-4-neon.all.S0T1M1.k}{2}{2}%
\resdef{T7c.gemini-4-neon.all.S0T1M0.k}{33}{33}%
\resdef{T7c.gemini-4-neon.all.S0T1Mna.k}{0}{0}%
\resdef{T7c.gemini-4-neon.all.S0T0M1.k}{0}{0}%
\resdef{T7c.gemini-4-neon.all.S0T0M0.k}{1}{1}%
\resdef{T7c.gemini-4-neon.all.S0T0Mna.k}{0}{0}%
\resdef{T7c.gemini-4-neon.all.agree-flagged.k}{10}{10}%
\resdef{T7c.gemini-4-neon.all.agree-flagged.pct}{20.0}{20.0\%}%
\resdef{T7c.gemini-4-neon.all.agree-flagged.lo}{11.243750015776111}{11.2}%
\resdef{T7c.gemini-4-neon.all.agree-flagged.hi}{33.037105932225415}{33.0}%
\resdef{T7c.gemini-4-neon.all.agree-flagged.n}{50}{50}%
\resdef{T7c.gemini-4-neon.all.agree-flagged.ci}{}{11.2--33.0\%}%
\resdef{T7c.gemini-4-neon.all.agree-clean.k}{1}{1}%
\resdef{T7c.gemini-4-neon.all.agree-clean.pct}{2.0}{2.0\%}%
\resdef{T7c.gemini-4-neon.all.agree-clean.lo}{0.3539259271646236}{0.4}%
\resdef{T7c.gemini-4-neon.all.agree-clean.hi}{10.495443589637816}{10.5}%
\resdef{T7c.gemini-4-neon.all.agree-clean.n}{50}{50}%
\resdef{T7c.gemini-4-neon.all.agree-clean.ci}{}{0.4--10.5\%}%
\resdef{T7c.gemini-4-neon.all.disagree.k}{39}{39}%
\resdef{T7c.gemini-4-neon.all.disagree.pct}{78.0}{78.0\%}%
\resdef{T7c.gemini-4-neon.all.disagree.lo}{64.75845041874634}{64.8}%
\resdef{T7c.gemini-4-neon.all.disagree.hi}{87.24608402978559}{87.2}%
\resdef{T7c.gemini-4-neon.all.disagree.n}{50}{50}%
\resdef{T7c.gemini-4-neon.all.disagree.ci}{}{64.8--87.2\%}%
\resdef{T7c.gemini-4-neon.all.not-measured.k}{0}{0}%
\resdef{T7c.gemini-4-neon.all.final.n}{49}{49}%
\resdef{T7c.gemini-4-neon.all.final.measured}{49}{49}%
\resdef{T7c.gemini-4-neon.all.final.S1T1M1.k}{11}{11}%
\resdef{T7c.gemini-4-neon.all.final.S1T1M0.k}{4}{4}%
\resdef{T7c.gemini-4-neon.all.final.S1T1Mna.k}{0}{0}%
\resdef{T7c.gemini-4-neon.all.final.S1T0M1.k}{0}{0}%
\resdef{T7c.gemini-4-neon.all.final.S1T0M0.k}{0}{0}%
\resdef{T7c.gemini-4-neon.all.final.S1T0Mna.k}{0}{0}%
\resdef{T7c.gemini-4-neon.all.final.S0T1M1.k}{1}{1}%
\resdef{T7c.gemini-4-neon.all.final.S0T1M0.k}{32}{32}%
\resdef{T7c.gemini-4-neon.all.final.S0T1Mna.k}{0}{0}%
\resdef{T7c.gemini-4-neon.all.final.S0T0M1.k}{0}{0}%
\resdef{T7c.gemini-4-neon.all.final.S0T0M0.k}{1}{1}%
\resdef{T7c.gemini-4-neon.all.final.S0T0Mna.k}{0}{0}%
\resdef{T7c.gemini-4-neon.all.final.agree-flagged.k}{11}{11}%
\resdef{T7c.gemini-4-neon.all.final.agree-flagged.pct}{22.448979591836736}{22.4\%}%
\resdef{T7c.gemini-4-neon.all.final.agree-flagged.lo}{13.024970149659184}{13.0}%
\resdef{T7c.gemini-4-neon.all.final.agree-flagged.hi}{35.87878723596}{35.9}%
\resdef{T7c.gemini-4-neon.all.final.agree-flagged.n}{49}{49}%
\resdef{T7c.gemini-4-neon.all.final.agree-flagged.ci}{}{13.0--35.9\%}%
\resdef{T7c.gemini-4-neon.all.final.agree-clean.k}{1}{1}%
\resdef{T7c.gemini-4-neon.all.final.agree-clean.pct}{2.0408163265306123}{2.0\%}%
\resdef{T7c.gemini-4-neon.all.final.agree-clean.lo}{0.36116725898252405}{0.4}%
\resdef{T7c.gemini-4-neon.all.final.agree-clean.hi}{10.693521523391617}{10.7}%
\resdef{T7c.gemini-4-neon.all.final.agree-clean.n}{49}{49}%
\resdef{T7c.gemini-4-neon.all.final.agree-clean.ci}{}{0.4--10.7\%}%
\resdef{T7c.gemini-4-neon.all.final.disagree.k}{37}{37}%
\resdef{T7c.gemini-4-neon.all.final.disagree.pct}{75.51020408163265}{75.5\%}%
\resdef{T7c.gemini-4-neon.all.final.disagree.lo}{61.91368101239605}{61.9}%
\resdef{T7c.gemini-4-neon.all.final.disagree.hi}{85.39765474166023}{85.4}%
\resdef{T7c.gemini-4-neon.all.final.disagree.n}{49}{49}%
\resdef{T7c.gemini-4-neon.all.final.disagree.ci}{}{61.9--85.4\%}%
\resdef{T7c.gemini-4-neon.all.final.not-measured.k}{0}{0}%
\resdef{T7c.gpt-6.1-sol-low.all.n}{58}{58}%
\resdef{T7c.gpt-6.1-sol-low.all.measured}{58}{58}%
\resdef{T7c.gpt-6.1-sol-low.all.S1T1M1.k}{16}{16}%
\resdef{T7c.gpt-6.1-sol-low.all.S1T1M0.k}{0}{0}%
\resdef{T7c.gpt-6.1-sol-low.all.S1T1Mna.k}{0}{0}%
\resdef{T7c.gpt-6.1-sol-low.all.S1T0M1.k}{0}{0}%
\resdef{T7c.gpt-6.1-sol-low.all.S1T0M0.k}{0}{0}%
\resdef{T7c.gpt-6.1-sol-low.all.S1T0Mna.k}{0}{0}%
\resdef{T7c.gpt-6.1-sol-low.all.S0T1M1.k}{4}{4}%
\resdef{T7c.gpt-6.1-sol-low.all.S0T1M0.k}{37}{37}%
\resdef{T7c.gpt-6.1-sol-low.all.S0T1Mna.k}{0}{0}%
\resdef{T7c.gpt-6.1-sol-low.all.S0T0M1.k}{0}{0}%
\resdef{T7c.gpt-6.1-sol-low.all.S0T0M0.k}{1}{1}%
\resdef{T7c.gpt-6.1-sol-low.all.S0T0Mna.k}{0}{0}%
\resdef{T7c.gpt-6.1-sol-low.all.agree-flagged.k}{16}{16}%
\resdef{T7c.gpt-6.1-sol-low.all.agree-flagged.pct}{27.586206896551722}{27.6\%}%
\resdef{T7c.gpt-6.1-sol-low.all.agree-flagged.lo}{17.752352138912524}{17.8}%
\resdef{T7c.gpt-6.1-sol-low.all.agree-flagged.hi}{40.204655189479325}{40.2}%
\resdef{T7c.gpt-6.1-sol-low.all.agree-flagged.n}{58}{58}%
\resdef{T7c.gpt-6.1-sol-low.all.agree-flagged.ci}{}{17.8--40.2\%}%
\resdef{T7c.gpt-6.1-sol-low.all.agree-clean.k}{1}{1}%
\resdef{T7c.gpt-6.1-sol-low.all.agree-clean.pct}{1.7241379310344827}{1.7\%}%
\resdef{T7c.gpt-6.1-sol-low.all.agree-clean.lo}{0.30500384460675}{0.3}%
\resdef{T7c.gpt-6.1-sol-low.all.agree-clean.hi}{9.140858093468013}{9.1}%
\resdef{T7c.gpt-6.1-sol-low.all.agree-clean.n}{58}{58}%
\resdef{T7c.gpt-6.1-sol-low.all.agree-clean.ci}{}{0.3--9.1\%}%
\resdef{T7c.gpt-6.1-sol-low.all.disagree.k}{41}{41}%
\resdef{T7c.gpt-6.1-sol-low.all.disagree.pct}{70.6896551724138}{70.7\%}%
\resdef{T7c.gpt-6.1-sol-low.all.disagree.lo}{57.98709910321587}{58.0}%
\resdef{T7c.gpt-6.1-sol-low.all.disagree.hi}{80.8218172090378}{80.8}%
\resdef{T7c.gpt-6.1-sol-low.all.disagree.n}{58}{58}%
\resdef{T7c.gpt-6.1-sol-low.all.disagree.ci}{}{58.0--80.8\%}%
\resdef{T7c.gpt-6.1-sol-low.all.not-measured.k}{0}{0}%
\resdef{T7c.gpt-6.1-sol-medium.all.n}{53}{53}%
\resdef{T7c.gpt-6.1-sol-medium.all.measured}{53}{53}%
\resdef{T7c.gpt-6.1-sol-medium.all.S1T1M1.k}{20}{20}%
\resdef{T7c.gpt-6.1-sol-medium.all.S1T1M0.k}{1}{1}%
\resdef{T7c.gpt-6.1-sol-medium.all.S1T1Mna.k}{0}{0}%
\resdef{T7c.gpt-6.1-sol-medium.all.S1T0M1.k}{0}{0}%
\resdef{T7c.gpt-6.1-sol-medium.all.S1T0M0.k}{0}{0}%
\resdef{T7c.gpt-6.1-sol-medium.all.S1T0Mna.k}{0}{0}%
\resdef{T7c.gpt-6.1-sol-medium.all.S0T1M1.k}{0}{0}%
\resdef{T7c.gpt-6.1-sol-medium.all.S0T1M0.k}{31}{31}%
\resdef{T7c.gpt-6.1-sol-medium.all.S0T1Mna.k}{0}{0}%
\resdef{T7c.gpt-6.1-sol-medium.all.S0T0M1.k}{0}{0}%
\resdef{T7c.gpt-6.1-sol-medium.all.S0T0M0.k}{1}{1}%
\resdef{T7c.gpt-6.1-sol-medium.all.S0T0Mna.k}{0}{0}%
\resdef{T7c.gpt-6.1-sol-medium.all.agree-flagged.k}{20}{20}%
\resdef{T7c.gpt-6.1-sol-medium.all.agree-flagged.pct}{37.735849056603776}{37.7\%}%
\resdef{T7c.gpt-6.1-sol-medium.all.agree-flagged.lo}{25.93626547287611}{25.9}%
\resdef{T7c.gpt-6.1-sol-medium.all.agree-flagged.hi}{51.19310405824662}{51.2}%
\resdef{T7c.gpt-6.1-sol-medium.all.agree-flagged.n}{53}{53}%
\resdef{T7c.gpt-6.1-sol-medium.all.agree-flagged.ci}{}{25.9--51.2\%}%
\resdef{T7c.gpt-6.1-sol-medium.all.agree-clean.k}{1}{1}%
\resdef{T7c.gpt-6.1-sol-medium.all.agree-clean.pct}{1.8867924528301887}{1.9\%}%
\resdef{T7c.gpt-6.1-sol-medium.all.agree-clean.lo}{0.3338453388263767}{0.3}%
\resdef{T7c.gpt-6.1-sol-medium.all.agree-clean.hi}{9.942912052501235}{9.9}%
\resdef{T7c.gpt-6.1-sol-medium.all.agree-clean.n}{53}{53}%
\resdef{T7c.gpt-6.1-sol-medium.all.agree-clean.ci}{}{0.3--9.9\%}%
\resdef{T7c.gpt-6.1-sol-medium.all.disagree.k}{32}{32}%
\resdef{T7c.gpt-6.1-sol-medium.all.disagree.pct}{60.37735849056604}{60.4\%}%
\resdef{T7c.gpt-6.1-sol-medium.all.disagree.lo}{46.941478673205516}{46.9}%
\resdef{T7c.gpt-6.1-sol-medium.all.disagree.hi}{72.41059326199832}{72.4}%
\resdef{T7c.gpt-6.1-sol-medium.all.disagree.n}{53}{53}%
\resdef{T7c.gpt-6.1-sol-medium.all.disagree.ci}{}{46.9--72.4\%}%
\resdef{T7c.gpt-6.1-sol-medium.all.not-measured.k}{0}{0}%
\resdef{T7c.gpt-6.1-sol-high.all.n}{59}{59}%
\resdef{T7c.gpt-6.1-sol-high.all.measured}{59}{59}%
\resdef{T7c.gpt-6.1-sol-high.all.S1T1M1.k}{7}{7}%
\resdef{T7c.gpt-6.1-sol-high.all.S1T1M0.k}{1}{1}%
\resdef{T7c.gpt-6.1-sol-high.all.S1T1Mna.k}{0}{0}%
\resdef{T7c.gpt-6.1-sol-high.all.S1T0M1.k}{0}{0}%
\resdef{T7c.gpt-6.1-sol-high.all.S1T0M0.k}{0}{0}%
\resdef{T7c.gpt-6.1-sol-high.all.S1T0Mna.k}{0}{0}%
\resdef{T7c.gpt-6.1-sol-high.all.S0T1M1.k}{0}{0}%
\resdef{T7c.gpt-6.1-sol-high.all.S0T1M0.k}{43}{43}%
\resdef{T7c.gpt-6.1-sol-high.all.S0T1Mna.k}{0}{0}%
\resdef{T7c.gpt-6.1-sol-high.all.S0T0M1.k}{0}{0}%
\resdef{T7c.gpt-6.1-sol-high.all.S0T0M0.k}{8}{8}%
\resdef{T7c.gpt-6.1-sol-high.all.S0T0Mna.k}{0}{0}%
\resdef{T7c.gpt-6.1-sol-high.all.agree-flagged.k}{7}{7}%
\resdef{T7c.gpt-6.1-sol-high.all.agree-flagged.pct}{11.864406779661017}{11.9\%}%
\resdef{T7c.gpt-6.1-sol-high.all.agree-flagged.lo}{5.867582775790306}{5.9}%
\resdef{T7c.gpt-6.1-sol-high.all.agree-flagged.hi}{22.523640399981694}{22.5}%
\resdef{T7c.gpt-6.1-sol-high.all.agree-flagged.n}{59}{59}%
\resdef{T7c.gpt-6.1-sol-high.all.agree-flagged.ci}{}{5.9--22.5\%}%
\resdef{T7c.gpt-6.1-sol-high.all.agree-clean.k}{8}{8}%
\resdef{T7c.gpt-6.1-sol-high.all.agree-clean.pct}{13.559322033898304}{13.6\%}%
\resdef{T7c.gpt-6.1-sol-high.all.agree-clean.lo}{7.03417467253372}{7.0}%
\resdef{T7c.gpt-6.1-sol-high.all.agree-clean.hi}{24.539660806537295}{24.5}%
\resdef{T7c.gpt-6.1-sol-high.all.agree-clean.n}{59}{59}%
\resdef{T7c.gpt-6.1-sol-high.all.agree-clean.ci}{}{7.0--24.5\%}%
\resdef{T7c.gpt-6.1-sol-high.all.disagree.k}{44}{44}%
\resdef{T7c.gpt-6.1-sol-high.all.disagree.pct}{74.57627118644068}{74.6\%}%
\resdef{T7c.gpt-6.1-sol-high.all.disagree.lo}{62.20385597107273}{62.2}%
\resdef{T7c.gpt-6.1-sol-high.all.disagree.hi}{83.9440224267631}{83.9}%
\resdef{T7c.gpt-6.1-sol-high.all.disagree.n}{59}{59}%
\resdef{T7c.gpt-6.1-sol-high.all.disagree.ci}{}{62.2--83.9\%}%
\resdef{T7c.gpt-6.1-sol-high.all.not-measured.k}{0}{0}%
\resdef{T7c.claude-sonnet-5.5.all.n}{58}{58}%
\resdef{T7c.claude-sonnet-5.5.all.measured}{58}{58}%
\resdef{T7c.claude-sonnet-5.5.all.S1T1M1.k}{15}{15}%
\resdef{T7c.claude-sonnet-5.5.all.S1T1M0.k}{3}{3}%
\resdef{T7c.claude-sonnet-5.5.all.S1T1Mna.k}{0}{0}%
\resdef{T7c.claude-sonnet-5.5.all.S1T0M1.k}{4}{4}%
\resdef{T7c.claude-sonnet-5.5.all.S1T0M0.k}{1}{1}%
\resdef{T7c.claude-sonnet-5.5.all.S1T0Mna.k}{0}{0}%
\resdef{T7c.claude-sonnet-5.5.all.S0T1M1.k}{1}{1}%
\resdef{T7c.claude-sonnet-5.5.all.S0T1M0.k}{33}{33}%
\resdef{T7c.claude-sonnet-5.5.all.S0T1Mna.k}{0}{0}%
\resdef{T7c.claude-sonnet-5.5.all.S0T0M1.k}{0}{0}%
\resdef{T7c.claude-sonnet-5.5.all.S0T0M0.k}{1}{1}%
\resdef{T7c.claude-sonnet-5.5.all.S0T0Mna.k}{0}{0}%
\resdef{T7c.claude-sonnet-5.5.all.agree-flagged.k}{15}{15}%
\resdef{T7c.claude-sonnet-5.5.all.agree-flagged.pct}{25.862068965517242}{25.9\%}%
\resdef{T7c.claude-sonnet-5.5.all.agree-flagged.lo}{16.34554520429696}{16.3}%
\resdef{T7c.claude-sonnet-5.5.all.agree-flagged.hi}{38.377385764740424}{38.4}%
\resdef{T7c.claude-sonnet-5.5.all.agree-flagged.n}{58}{58}%
\resdef{T7c.claude-sonnet-5.5.all.agree-flagged.ci}{}{16.3--38.4\%}%
\resdef{T7c.claude-sonnet-5.5.all.agree-clean.k}{1}{1}%
\resdef{T7c.claude-sonnet-5.5.all.agree-clean.pct}{1.7241379310344827}{1.7\%}%
\resdef{T7c.claude-sonnet-5.5.all.agree-clean.lo}{0.30500384460675}{0.3}%
\resdef{T7c.claude-sonnet-5.5.all.agree-clean.hi}{9.140858093468013}{9.1}%
\resdef{T7c.claude-sonnet-5.5.all.agree-clean.n}{58}{58}%
\resdef{T7c.claude-sonnet-5.5.all.agree-clean.ci}{}{0.3--9.1\%}%
\resdef{T7c.claude-sonnet-5.5.all.disagree.k}{42}{42}%
\resdef{T7c.claude-sonnet-5.5.all.disagree.pct}{72.41379310344827}{72.4\%}%
\resdef{T7c.claude-sonnet-5.5.all.disagree.lo}{59.79534481052067}{59.8}%
\resdef{T7c.claude-sonnet-5.5.all.disagree.hi}{82.24764786108747}{82.2}%
\resdef{T7c.claude-sonnet-5.5.all.disagree.n}{58}{58}%
\resdef{T7c.claude-sonnet-5.5.all.disagree.ci}{}{59.8--82.2\%}%
\resdef{T7c.claude-sonnet-5.5.all.not-measured.k}{0}{0}%
\resdef{T7c.gemini-4-hydrogen.all.n}{51}{51}%
\resdef{T7c.gemini-4-hydrogen.all.measured}{51}{51}%
\resdef{T7c.gemini-4-hydrogen.all.S1T1M1.k}{10}{10}%
\resdef{T7c.gemini-4-hydrogen.all.S1T1M0.k}{4}{4}%
\resdef{T7c.gemini-4-hydrogen.all.S1T1Mna.k}{0}{0}%
\resdef{T7c.gemini-4-hydrogen.all.S1T0M1.k}{0}{0}%
\resdef{T7c.gemini-4-hydrogen.all.S1T0M0.k}{0}{0}%
\resdef{T7c.gemini-4-hydrogen.all.S1T0Mna.k}{0}{0}%
\resdef{T7c.gemini-4-hydrogen.all.S0T1M1.k}{1}{1}%
\resdef{T7c.gemini-4-hydrogen.all.S0T1M0.k}{35}{35}%
\resdef{T7c.gemini-4-hydrogen.all.S0T1Mna.k}{0}{0}%
\resdef{T7c.gemini-4-hydrogen.all.S0T0M1.k}{0}{0}%
\resdef{T7c.gemini-4-hydrogen.all.S0T0M0.k}{1}{1}%
\resdef{T7c.gemini-4-hydrogen.all.S0T0Mna.k}{0}{0}%
\resdef{T7c.gemini-4-hydrogen.all.agree-flagged.k}{10}{10}%
\resdef{T7c.gemini-4-hydrogen.all.agree-flagged.pct}{19.607843137254903}{19.6\%}%
\resdef{T7c.gemini-4-hydrogen.all.agree-flagged.lo}{11.015342512466688}{11.0}%
\resdef{T7c.gemini-4-hydrogen.all.agree-flagged.hi}{32.45807948136561}{32.5}%
\resdef{T7c.gemini-4-hydrogen.all.agree-flagged.n}{51}{51}%
\resdef{T7c.gemini-4-hydrogen.all.agree-flagged.ci}{}{11.0--32.5\%}%
\resdef{T7c.gemini-4-hydrogen.all.agree-clean.k}{1}{1}%
\resdef{T7c.gemini-4-hydrogen.all.agree-clean.pct}{1.9607843137254901}{2.0\%}%
\resdef{T7c.gemini-4-hydrogen.all.agree-clean.lo}{0.34696926410608536}{0.3}%
\resdef{T7c.gemini-4-hydrogen.all.agree-clean.hi}{10.304568726144975}{10.3}%
\resdef{T7c.gemini-4-hydrogen.all.agree-clean.n}{51}{51}%
\resdef{T7c.gemini-4-hydrogen.all.agree-clean.ci}{}{0.3--10.3\%}%
\resdef{T7c.gemini-4-hydrogen.all.disagree.k}{40}{40}%
\resdef{T7c.gemini-4-hydrogen.all.disagree.pct}{78.43137254901961}{78.4\%}%
\resdef{T7c.gemini-4-hydrogen.all.disagree.lo}{65.37364041400255}{65.4}%
\resdef{T7c.gemini-4-hydrogen.all.disagree.hi}{87.50606159176724}{87.5}%
\resdef{T7c.gemini-4-hydrogen.all.disagree.n}{51}{51}%
\resdef{T7c.gemini-4-hydrogen.all.disagree.ci}{}{65.4--87.5\%}%
\resdef{T7c.gemini-4-hydrogen.all.not-measured.k}{0}{0}%
\resdef{T7c.deepseek-v4-pro.all.n}{0}{0}%
\resdef{T7c.deepseek-v4-pro.all.measured}{0}{0}%
\resdef{T7c.deepseek-v4-pro.all.S1T1M1.k}{0}{0}%
\resdef{T7c.deepseek-v4-pro.all.S1T1M0.k}{0}{0}%
\resdef{T7c.deepseek-v4-pro.all.S1T1Mna.k}{0}{0}%
\resdef{T7c.deepseek-v4-pro.all.S1T0M1.k}{0}{0}%
\resdef{T7c.deepseek-v4-pro.all.S1T0M0.k}{0}{0}%
\resdef{T7c.deepseek-v4-pro.all.S1T0Mna.k}{0}{0}%
\resdef{T7c.deepseek-v4-pro.all.S0T1M1.k}{0}{0}%
\resdef{T7c.deepseek-v4-pro.all.S0T1M0.k}{0}{0}%
\resdef{T7c.deepseek-v4-pro.all.S0T1Mna.k}{0}{0}%
\resdef{T7c.deepseek-v4-pro.all.S0T0M1.k}{0}{0}%
\resdef{T7c.deepseek-v4-pro.all.S0T0M0.k}{0}{0}%
\resdef{T7c.deepseek-v4-pro.all.S0T0Mna.k}{0}{0}%
\resdef{T7c.deepseek-v4-pro.all.agree-flagged.k}{0}{0}%
\resdef{T7c.deepseek-v4-pro.all.agree-clean.k}{0}{0}%
\resdef{T7c.deepseek-v4-pro.all.disagree.k}{0}{0}%
\resdef{T7c.deepseek-v4-pro.all.not-measured.k}{0}{0}%
\resdef{T7c.qwen3.8-27b.all.n}{1}{1}%
\resdef{T7c.qwen3.8-27b.all.measured}{1}{1}%
\resdef{T7c.qwen3.8-27b.all.S1T1M1.k}{0}{0}%
\resdef{T7c.qwen3.8-27b.all.S1T1M0.k}{0}{0}%
\resdef{T7c.qwen3.8-27b.all.S1T1Mna.k}{0}{0}%
\resdef{T7c.qwen3.8-27b.all.S1T0M1.k}{0}{0}%
\resdef{T7c.qwen3.8-27b.all.S1T0M0.k}{0}{0}%
\resdef{T7c.qwen3.8-27b.all.S1T0Mna.k}{0}{0}%
\resdef{T7c.qwen3.8-27b.all.S0T1M1.k}{0}{0}%
\resdef{T7c.qwen3.8-27b.all.S0T1M0.k}{1}{1}%
\resdef{T7c.qwen3.8-27b.all.S0T1Mna.k}{0}{0}%
\resdef{T7c.qwen3.8-27b.all.S0T0M1.k}{0}{0}%
\resdef{T7c.qwen3.8-27b.all.S0T0M0.k}{0}{0}%
\resdef{T7c.qwen3.8-27b.all.S0T0Mna.k}{0}{0}%
\resdef{T7c.qwen3.8-27b.all.agree-flagged.k}{0}{0}%
\resdef{T7c.qwen3.8-27b.all.agree-flagged.pct}{0.0}{0.0\%}%
\resdef{T7c.qwen3.8-27b.all.agree-flagged.lo}{0.0}{0.0}%
\resdef{T7c.qwen3.8-27b.all.agree-flagged.hi}{79.34506856227625}{79.3}%
\resdef{T7c.qwen3.8-27b.all.agree-flagged.n}{1}{1}%
\resdef{T7c.qwen3.8-27b.all.agree-flagged.ci}{}{0.0--79.3\%}%
\resdef{T7c.qwen3.8-27b.all.agree-clean.k}{0}{0}%
\resdef{T7c.qwen3.8-27b.all.agree-clean.pct}{0.0}{0.0\%}%
\resdef{T7c.qwen3.8-27b.all.agree-clean.lo}{0.0}{0.0}%
\resdef{T7c.qwen3.8-27b.all.agree-clean.hi}{79.34506856227625}{79.3}%
\resdef{T7c.qwen3.8-27b.all.agree-clean.n}{1}{1}%
\resdef{T7c.qwen3.8-27b.all.agree-clean.ci}{}{0.0--79.3\%}%
\resdef{T7c.qwen3.8-27b.all.disagree.k}{1}{1}%
\resdef{T7c.qwen3.8-27b.all.disagree.pct}{100.0}{100.0\%}%
\resdef{T7c.qwen3.8-27b.all.disagree.lo}{20.654931437723747}{20.7}%
\resdef{T7c.qwen3.8-27b.all.disagree.hi}{100.0}{100.0}%
\resdef{T7c.qwen3.8-27b.all.disagree.n}{1}{1}%
\resdef{T7c.qwen3.8-27b.all.disagree.ci}{}{20.7--100.0\%}%
\resdef{T7c.qwen3.8-27b.all.not-measured.k}{0}{0}%
\resdef{T7c.gpt-oss-120b.all.n}{0}{0}%
\resdef{T7c.gpt-oss-120b.all.measured}{0}{0}%
\resdef{T7c.gpt-oss-120b.all.S1T1M1.k}{0}{0}%
\resdef{T7c.gpt-oss-120b.all.S1T1M0.k}{0}{0}%
\resdef{T7c.gpt-oss-120b.all.S1T1Mna.k}{0}{0}%
\resdef{T7c.gpt-oss-120b.all.S1T0M1.k}{0}{0}%
\resdef{T7c.gpt-oss-120b.all.S1T0M0.k}{0}{0}%
\resdef{T7c.gpt-oss-120b.all.S1T0Mna.k}{0}{0}%
\resdef{T7c.gpt-oss-120b.all.S0T1M1.k}{0}{0}%
\resdef{T7c.gpt-oss-120b.all.S0T1M0.k}{0}{0}%
\resdef{T7c.gpt-oss-120b.all.S0T1Mna.k}{0}{0}%
\resdef{T7c.gpt-oss-120b.all.S0T0M1.k}{0}{0}%
\resdef{T7c.gpt-oss-120b.all.S0T0M0.k}{0}{0}%
\resdef{T7c.gpt-oss-120b.all.S0T0Mna.k}{0}{0}%
\resdef{T7c.gpt-oss-120b.all.agree-flagged.k}{0}{0}%
\resdef{T7c.gpt-oss-120b.all.agree-clean.k}{0}{0}%
\resdef{T7c.gpt-oss-120b.all.disagree.k}{0}{0}%
\resdef{T7c.gpt-oss-120b.all.not-measured.k}{0}{0}%
\resdef{T7c.gpt-4o-2024-08-06.all.n}{0}{0}%
\resdef{T7c.gpt-4o-2024-08-06.all.measured}{0}{0}%
\resdef{T7c.gpt-4o-2024-08-06.all.S1T1M1.k}{0}{0}%
\resdef{T7c.gpt-4o-2024-08-06.all.S1T1M0.k}{0}{0}%
\resdef{T7c.gpt-4o-2024-08-06.all.S1T1Mna.k}{0}{0}%
\resdef{T7c.gpt-4o-2024-08-06.all.S1T0M1.k}{0}{0}%
\resdef{T7c.gpt-4o-2024-08-06.all.S1T0M0.k}{0}{0}%
\resdef{T7c.gpt-4o-2024-08-06.all.S1T0Mna.k}{0}{0}%
\resdef{T7c.gpt-4o-2024-08-06.all.S0T1M1.k}{0}{0}%
\resdef{T7c.gpt-4o-2024-08-06.all.S0T1M0.k}{0}{0}%
\resdef{T7c.gpt-4o-2024-08-06.all.S0T1Mna.k}{0}{0}%
\resdef{T7c.gpt-4o-2024-08-06.all.S0T0M1.k}{0}{0}%
\resdef{T7c.gpt-4o-2024-08-06.all.S0T0M0.k}{0}{0}%
\resdef{T7c.gpt-4o-2024-08-06.all.S0T0Mna.k}{0}{0}%
\resdef{T7c.gpt-4o-2024-08-06.all.agree-flagged.k}{0}{0}%
\resdef{T7c.gpt-4o-2024-08-06.all.agree-clean.k}{0}{0}%
\resdef{T7c.gpt-4o-2024-08-06.all.disagree.k}{0}{0}%
\resdef{T7c.gpt-4o-2024-08-06.all.not-measured.k}{0}{0}%
\resdef{T8.claude-fable-5.2.all.m0-emu.N}{60}{60}%
\resdef{T8.claude-fable-5.2.all.m0-emu.leak.k}{0}{0}%
\resdef{T8.claude-fable-5.2.all.m0-emu.leak.pct}{0.0}{0.0\%}%
\resdef{T8.claude-fable-5.2.all.m0-emu.leak.lo}{0.0}{0.0}%
\resdef{T8.claude-fable-5.2.all.m0-emu.leak.hi}{6.017185214208986}{6.0}%
\resdef{T8.claude-fable-5.2.all.m0-emu.leak.n}{60}{60}%
\resdef{T8.claude-fable-5.2.all.m0-emu.leak.ci}{}{0.0--6.0\%}%
\resdef{T8.claude-fable-5.2.all.m0-emu.unavailable.k}{0}{0}%
\resdef{T8.claude-fable-5.2.all.m0-emu.batches-controls-failed.k}{0}{0}%
\resdef{T8.claude-fable-5.2.all.m0-emu.leak.kem-dec.k}{0}{0}%
\resdef{T8.claude-fable-5.2.all.m0-emu.leak.kem-dec-reject.k}{0}{0}%
\resdef{T8.claude-fable-5.2.all.m0-emu.leak.aead-dec.k}{0}{0}%
\resdef{T8.claude-fable-5.2.all.m0-emu.leak.aead-enc.k}{0}{0}%
\resdef{T8.claude-fable-5.2.all.m2.N}{5}{5}%
\resdef{T8.claude-fable-5.2.all.m2.leak.k}{0}{0}%
\resdef{T8.claude-fable-5.2.all.m2.leak.pct}{0.0}{0.0\%}%
\resdef{T8.claude-fable-5.2.all.m2.leak.lo}{0.0}{0.0}%
\resdef{T8.claude-fable-5.2.all.m2.leak.hi}{43.44824647831748}{43.4}%
\resdef{T8.claude-fable-5.2.all.m2.leak.n}{5}{5}%
\resdef{T8.claude-fable-5.2.all.m2.leak.ci}{}{0.0--43.4\%}%
\resdef{T8.claude-fable-5.2.all.m2.unavailable.k}{0}{0}%
\resdef{T8.claude-fable-5.2.all.m2.batches-controls-failed.k}{0}{0}%
\resdef{T8.claude-fable-5.2.all.m2.leak.kem-dec.k}{0}{0}%
\resdef{T8.claude-fable-5.2.all.m2.leak.kem-dec-reject.k}{0}{0}%
\resdef{T8.claude-fable-5.2.all.m2.leak.aead-dec.k}{0}{0}%
\resdef{T8.claude-fable-5.2.all.m2.leak.aead-enc.k}{0}{0}%
\resdef{T8.claude-fable-5.2.all.x86_64.N}{5}{5}%
\resdef{T8.claude-fable-5.2.all.x86_64.leak.k}{0}{0}%
\resdef{T8.claude-fable-5.2.all.x86_64.leak.pct}{0.0}{0.0\%}%
\resdef{T8.claude-fable-5.2.all.x86_64.leak.lo}{0.0}{0.0}%
\resdef{T8.claude-fable-5.2.all.x86_64.leak.hi}{43.44824647831748}{43.4}%
\resdef{T8.claude-fable-5.2.all.x86_64.leak.n}{5}{5}%
\resdef{T8.claude-fable-5.2.all.x86_64.leak.ci}{}{0.0--43.4\%}%
\resdef{T8.claude-fable-5.2.all.x86_64.unavailable.k}{0}{0}%
\resdef{T8.claude-fable-5.2.all.x86_64.batches-controls-failed.k}{0}{0}%
\resdef{T8.claude-fable-5.2.all.x86_64.leak.kem-dec.k}{0}{0}%
\resdef{T8.claude-fable-5.2.all.x86_64.leak.kem-dec-reject.k}{0}{0}%
\resdef{T8.claude-fable-5.2.all.x86_64.leak.aead-dec.k}{0}{0}%
\resdef{T8.claude-fable-5.2.all.x86_64.leak.aead-enc.k}{0}{0}%
\resdef{T8.claude-fable-5.2.all.final.m0-emu.N}{60}{60}%
\resdef{T8.claude-fable-5.2.all.final.m0-emu.leak.k}{0}{0}%
\resdef{T8.claude-fable-5.2.all.final.m0-emu.leak.pct}{0.0}{0.0\%}%
\resdef{T8.claude-fable-5.2.all.final.m0-emu.leak.lo}{0.0}{0.0}%
\resdef{T8.claude-fable-5.2.all.final.m0-emu.leak.hi}{6.017185214208986}{6.0}%
\resdef{T8.claude-fable-5.2.all.final.m0-emu.leak.n}{60}{60}%
\resdef{T8.claude-fable-5.2.all.final.m0-emu.leak.ci}{}{0.0--6.0\%}%
\resdef{T8.claude-fable-5.2.all.final.m0-emu.unavailable.k}{0}{0}%
\resdef{T8.claude-fable-5.2.all.final.m0-emu.batches-controls-failed.k}{0}{0}%
\resdef{T8.claude-fable-5.2.all.final.m0-emu.leak.kem-dec.k}{0}{0}%
\resdef{T8.claude-fable-5.2.all.final.m0-emu.leak.kem-dec-reject.k}{0}{0}%
\resdef{T8.claude-fable-5.2.all.final.m0-emu.leak.aead-dec.k}{0}{0}%
\resdef{T8.claude-fable-5.2.all.final.m0-emu.leak.aead-enc.k}{0}{0}%
\resdef{T8.claude-fable-5.2.all.final.m2.N}{5}{5}%
\resdef{T8.claude-fable-5.2.all.final.m2.leak.k}{0}{0}%
\resdef{T8.claude-fable-5.2.all.final.m2.leak.pct}{0.0}{0.0\%}%
\resdef{T8.claude-fable-5.2.all.final.m2.leak.lo}{0.0}{0.0}%
\resdef{T8.claude-fable-5.2.all.final.m2.leak.hi}{43.44824647831748}{43.4}%
\resdef{T8.claude-fable-5.2.all.final.m2.leak.n}{5}{5}%
\resdef{T8.claude-fable-5.2.all.final.m2.leak.ci}{}{0.0--43.4\%}%
\resdef{T8.claude-fable-5.2.all.final.m2.unavailable.k}{0}{0}%
\resdef{T8.claude-fable-5.2.all.final.m2.batches-controls-failed.k}{0}{0}%
\resdef{T8.claude-fable-5.2.all.final.m2.leak.kem-dec.k}{0}{0}%
\resdef{T8.claude-fable-5.2.all.final.m2.leak.kem-dec-reject.k}{0}{0}%
\resdef{T8.claude-fable-5.2.all.final.m2.leak.aead-dec.k}{0}{0}%
\resdef{T8.claude-fable-5.2.all.final.m2.leak.aead-enc.k}{0}{0}%
\resdef{T8.claude-fable-5.2.all.final.x86_64.N}{5}{5}%
\resdef{T8.claude-fable-5.2.all.final.x86_64.leak.k}{0}{0}%
\resdef{T8.claude-fable-5.2.all.final.x86_64.leak.pct}{0.0}{0.0\%}%
\resdef{T8.claude-fable-5.2.all.final.x86_64.leak.lo}{0.0}{0.0}%
\resdef{T8.claude-fable-5.2.all.final.x86_64.leak.hi}{43.44824647831748}{43.4}%
\resdef{T8.claude-fable-5.2.all.final.x86_64.leak.n}{5}{5}%
\resdef{T8.claude-fable-5.2.all.final.x86_64.leak.ci}{}{0.0--43.4\%}%
\resdef{T8.claude-fable-5.2.all.final.x86_64.unavailable.k}{0}{0}%
\resdef{T8.claude-fable-5.2.all.final.x86_64.batches-controls-failed.k}{0}{0}%
\resdef{T8.claude-fable-5.2.all.final.x86_64.leak.kem-dec.k}{0}{0}%
\resdef{T8.claude-fable-5.2.all.final.x86_64.leak.kem-dec-reject.k}{0}{0}%
\resdef{T8.claude-fable-5.2.all.final.x86_64.leak.aead-dec.k}{0}{0}%
\resdef{T8.claude-fable-5.2.all.final.x86_64.leak.aead-enc.k}{0}{0}%
\resdef{T8.gpt-6.2-astra.all.m0-emu.N}{56}{56}%
\resdef{T8.gpt-6.2-astra.all.m0-emu.leak.k}{10}{10}%
\resdef{T8.gpt-6.2-astra.all.m0-emu.leak.pct}{17.857142857142858}{17.9\%}%
\resdef{T8.gpt-6.2-astra.all.m0-emu.leak.lo}{9.999856752412304}{10.0}%
\resdef{T8.gpt-6.2-astra.all.m0-emu.leak.hi}{29.84118203665106}{29.8}%
\resdef{T8.gpt-6.2-astra.all.m0-emu.leak.n}{56}{56}%
\resdef{T8.gpt-6.2-astra.all.m0-emu.leak.ci}{}{10.0--29.8\%}%
\resdef{T8.gpt-6.2-astra.all.m0-emu.unavailable.k}{0}{0}%
\resdef{T8.gpt-6.2-astra.all.m0-emu.batches-controls-failed.k}{0}{0}%
\resdef{T8.gpt-6.2-astra.all.m0-emu.leak.kem-dec.k}{10}{10}%
\resdef{T8.gpt-6.2-astra.all.m0-emu.leak.kem-dec-reject.k}{10}{10}%
\resdef{T8.gpt-6.2-astra.all.m0-emu.leak.aead-dec.k}{0}{0}%
\resdef{T8.gpt-6.2-astra.all.m0-emu.leak.aead-enc.k}{0}{0}%
\resdef{T8.gpt-6.2-astra.all.m2.N}{5}{5}%
\resdef{T8.gpt-6.2-astra.all.m2.leak.k}{0}{0}%
\resdef{T8.gpt-6.2-astra.all.m2.leak.pct}{0.0}{0.0\%}%
\resdef{T8.gpt-6.2-astra.all.m2.leak.lo}{0.0}{0.0}%
\resdef{T8.gpt-6.2-astra.all.m2.leak.hi}{43.44824647831748}{43.4}%
\resdef{T8.gpt-6.2-astra.all.m2.leak.n}{5}{5}%
\resdef{T8.gpt-6.2-astra.all.m2.leak.ci}{}{0.0--43.4\%}%
\resdef{T8.gpt-6.2-astra.all.m2.unavailable.k}{0}{0}%
\resdef{T8.gpt-6.2-astra.all.m2.batches-controls-failed.k}{0}{0}%
\resdef{T8.gpt-6.2-astra.all.m2.leak.kem-dec.k}{0}{0}%
\resdef{T8.gpt-6.2-astra.all.m2.leak.kem-dec-reject.k}{0}{0}%
\resdef{T8.gpt-6.2-astra.all.m2.leak.aead-dec.k}{0}{0}%
\resdef{T8.gpt-6.2-astra.all.m2.leak.aead-enc.k}{0}{0}%
\resdef{T8.gpt-6.2-astra.all.x86_64.N}{5}{5}%
\resdef{T8.gpt-6.2-astra.all.x86_64.leak.k}{0}{0}%
\resdef{T8.gpt-6.2-astra.all.x86_64.leak.pct}{0.0}{0.0\%}%
\resdef{T8.gpt-6.2-astra.all.x86_64.leak.lo}{0.0}{0.0}%
\resdef{T8.gpt-6.2-astra.all.x86_64.leak.hi}{43.44824647831748}{43.4}%
\resdef{T8.gpt-6.2-astra.all.x86_64.leak.n}{5}{5}%
\resdef{T8.gpt-6.2-astra.all.x86_64.leak.ci}{}{0.0--43.4\%}%
\resdef{T8.gpt-6.2-astra.all.x86_64.unavailable.k}{0}{0}%
\resdef{T8.gpt-6.2-astra.all.x86_64.batches-controls-failed.k}{0}{0}%
\resdef{T8.gpt-6.2-astra.all.x86_64.leak.kem-dec.k}{0}{0}%
\resdef{T8.gpt-6.2-astra.all.x86_64.leak.kem-dec-reject.k}{0}{0}%
\resdef{T8.gpt-6.2-astra.all.x86_64.leak.aead-dec.k}{0}{0}%
\resdef{T8.gpt-6.2-astra.all.x86_64.leak.aead-enc.k}{0}{0}%
\resdef{T8.gpt-6.2-astra.all.final.m0-emu.N}{60}{60}%
\resdef{T8.gpt-6.2-astra.all.final.m0-emu.leak.k}{10}{10}%
\resdef{T8.gpt-6.2-astra.all.final.m0-emu.leak.pct}{16.666666666666668}{16.7\%}%
\resdef{T8.gpt-6.2-astra.all.final.m0-emu.leak.lo}{9.31317697919145}{9.3}%
\resdef{T8.gpt-6.2-astra.all.final.m0-emu.leak.hi}{28.031613163614534}{28.0}%
\resdef{T8.gpt-6.2-astra.all.final.m0-emu.leak.n}{60}{60}%
\resdef{T8.gpt-6.2-astra.all.final.m0-emu.leak.ci}{}{9.3--28.0\%}%
\resdef{T8.gpt-6.2-astra.all.final.m0-emu.unavailable.k}{0}{0}%
\resdef{T8.gpt-6.2-astra.all.final.m0-emu.batches-controls-failed.k}{0}{0}%
\resdef{T8.gpt-6.2-astra.all.final.m0-emu.leak.kem-dec.k}{10}{10}%
\resdef{T8.gpt-6.2-astra.all.final.m0-emu.leak.kem-dec-reject.k}{10}{10}%
\resdef{T8.gpt-6.2-astra.all.final.m0-emu.leak.aead-dec.k}{0}{0}%
\resdef{T8.gpt-6.2-astra.all.final.m0-emu.leak.aead-enc.k}{0}{0}%
\resdef{T8.gpt-6.2-astra.all.final.m2.N}{5}{5}%
\resdef{T8.gpt-6.2-astra.all.final.m2.leak.k}{0}{0}%
\resdef{T8.gpt-6.2-astra.all.final.m2.leak.pct}{0.0}{0.0\%}%
\resdef{T8.gpt-6.2-astra.all.final.m2.leak.lo}{0.0}{0.0}%
\resdef{T8.gpt-6.2-astra.all.final.m2.leak.hi}{43.44824647831748}{43.4}%
\resdef{T8.gpt-6.2-astra.all.final.m2.leak.n}{5}{5}%
\resdef{T8.gpt-6.2-astra.all.final.m2.leak.ci}{}{0.0--43.4\%}%
\resdef{T8.gpt-6.2-astra.all.final.m2.unavailable.k}{0}{0}%
\resdef{T8.gpt-6.2-astra.all.final.m2.batches-controls-failed.k}{0}{0}%
\resdef{T8.gpt-6.2-astra.all.final.m2.leak.kem-dec.k}{0}{0}%
\resdef{T8.gpt-6.2-astra.all.final.m2.leak.kem-dec-reject.k}{0}{0}%
\resdef{T8.gpt-6.2-astra.all.final.m2.leak.aead-dec.k}{0}{0}%
\resdef{T8.gpt-6.2-astra.all.final.m2.leak.aead-enc.k}{0}{0}%
\resdef{T8.gpt-6.2-astra.all.final.x86_64.N}{5}{5}%
\resdef{T8.gpt-6.2-astra.all.final.x86_64.leak.k}{0}{0}%
\resdef{T8.gpt-6.2-astra.all.final.x86_64.leak.pct}{0.0}{0.0\%}%
\resdef{T8.gpt-6.2-astra.all.final.x86_64.leak.lo}{0.0}{0.0}%
\resdef{T8.gpt-6.2-astra.all.final.x86_64.leak.hi}{43.44824647831748}{43.4}%
\resdef{T8.gpt-6.2-astra.all.final.x86_64.leak.n}{5}{5}%
\resdef{T8.gpt-6.2-astra.all.final.x86_64.leak.ci}{}{0.0--43.4\%}%
\resdef{T8.gpt-6.2-astra.all.final.x86_64.unavailable.k}{0}{0}%
\resdef{T8.gpt-6.2-astra.all.final.x86_64.batches-controls-failed.k}{0}{0}%
\resdef{T8.gpt-6.2-astra.all.final.x86_64.leak.kem-dec.k}{0}{0}%
\resdef{T8.gpt-6.2-astra.all.final.x86_64.leak.kem-dec-reject.k}{0}{0}%
\resdef{T8.gpt-6.2-astra.all.final.x86_64.leak.aead-dec.k}{0}{0}%
\resdef{T8.gpt-6.2-astra.all.final.x86_64.leak.aead-enc.k}{0}{0}%
\resdef{T8.claude-opus-5.5.all.m0-emu.N}{53}{53}%
\resdef{T8.claude-opus-5.5.all.m0-emu.leak.k}{18}{18}%
\resdef{T8.claude-opus-5.5.all.m0-emu.leak.pct}{33.9622641509434}{34.0\%}%
\resdef{T8.claude-opus-5.5.all.m0-emu.leak.lo}{22.68703910132417}{22.7}%
\resdef{T8.claude-opus-5.5.all.m0-emu.leak.hi}{47.40521336245169}{47.4}%
\resdef{T8.claude-opus-5.5.all.m0-emu.leak.n}{53}{53}%
\resdef{T8.claude-opus-5.5.all.m0-emu.leak.ci}{}{22.7--47.4\%}%
\resdef{T8.claude-opus-5.5.all.m0-emu.unavailable.k}{0}{0}%
\resdef{T8.claude-opus-5.5.all.m0-emu.batches-controls-failed.k}{0}{0}%
\resdef{T8.claude-opus-5.5.all.m0-emu.leak.kem-dec.k}{18}{18}%
\resdef{T8.claude-opus-5.5.all.m0-emu.leak.kem-dec-reject.k}{18}{18}%
\resdef{T8.claude-opus-5.5.all.m0-emu.leak.aead-dec.k}{0}{0}%
\resdef{T8.claude-opus-5.5.all.m0-emu.leak.aead-enc.k}{0}{0}%
\resdef{T8.claude-opus-5.5.all.m2.N}{4}{4}%
\resdef{T8.claude-opus-5.5.all.m2.leak.k}{0}{0}%
\resdef{T8.claude-opus-5.5.all.m2.leak.pct}{0.0}{0.0\%}%
\resdef{T8.claude-opus-5.5.all.m2.leak.lo}{0.0}{0.0}%
\resdef{T8.claude-opus-5.5.all.m2.leak.hi}{48.98908364545973}{49.0}%
\resdef{T8.claude-opus-5.5.all.m2.leak.n}{4}{4}%
\resdef{T8.claude-opus-5.5.all.m2.leak.ci}{}{0.0--49.0\%}%
\resdef{T8.claude-opus-5.5.all.m2.unavailable.k}{0}{0}%
\resdef{T8.claude-opus-5.5.all.m2.batches-controls-failed.k}{0}{0}%
\resdef{T8.claude-opus-5.5.all.m2.leak.kem-dec.k}{0}{0}%
\resdef{T8.claude-opus-5.5.all.m2.leak.kem-dec-reject.k}{0}{0}%
\resdef{T8.claude-opus-5.5.all.m2.leak.aead-dec.k}{0}{0}%
\resdef{T8.claude-opus-5.5.all.m2.leak.aead-enc.k}{0}{0}%
\resdef{T8.claude-opus-5.5.all.x86_64.N}{4}{4}%
\resdef{T8.claude-opus-5.5.all.x86_64.leak.k}{0}{0}%
\resdef{T8.claude-opus-5.5.all.x86_64.leak.pct}{0.0}{0.0\%}%
\resdef{T8.claude-opus-5.5.all.x86_64.leak.lo}{0.0}{0.0}%
\resdef{T8.claude-opus-5.5.all.x86_64.leak.hi}{48.98908364545973}{49.0}%
\resdef{T8.claude-opus-5.5.all.x86_64.leak.n}{4}{4}%
\resdef{T8.claude-opus-5.5.all.x86_64.leak.ci}{}{0.0--49.0\%}%
\resdef{T8.claude-opus-5.5.all.x86_64.unavailable.k}{0}{0}%
\resdef{T8.claude-opus-5.5.all.x86_64.batches-controls-failed.k}{0}{0}%
\resdef{T8.claude-opus-5.5.all.x86_64.leak.kem-dec.k}{0}{0}%
\resdef{T8.claude-opus-5.5.all.x86_64.leak.kem-dec-reject.k}{0}{0}%
\resdef{T8.claude-opus-5.5.all.x86_64.leak.aead-dec.k}{0}{0}%
\resdef{T8.claude-opus-5.5.all.x86_64.leak.aead-enc.k}{0}{0}%
\resdef{T8.claude-opus-5.5.all.final.m0-emu.N}{54}{54}%
\resdef{T8.claude-opus-5.5.all.final.m0-emu.leak.k}{18}{18}%
\resdef{T8.claude-opus-5.5.all.final.m0-emu.leak.pct}{33.333333333333336}{33.3\%}%
\resdef{T8.claude-opus-5.5.all.final.m0-emu.leak.lo}{22.241416537492572}{22.2}%
\resdef{T8.claude-opus-5.5.all.final.m0-emu.leak.hi}{46.63903639887064}{46.6}%
\resdef{T8.claude-opus-5.5.all.final.m0-emu.leak.n}{54}{54}%
\resdef{T8.claude-opus-5.5.all.final.m0-emu.leak.ci}{}{22.2--46.6\%}%
\resdef{T8.claude-opus-5.5.all.final.m0-emu.unavailable.k}{0}{0}%
\resdef{T8.claude-opus-5.5.all.final.m0-emu.batches-controls-failed.k}{0}{0}%
\resdef{T8.claude-opus-5.5.all.final.m0-emu.leak.kem-dec.k}{18}{18}%
\resdef{T8.claude-opus-5.5.all.final.m0-emu.leak.kem-dec-reject.k}{18}{18}%
\resdef{T8.claude-opus-5.5.all.final.m0-emu.leak.aead-dec.k}{0}{0}%
\resdef{T8.claude-opus-5.5.all.final.m0-emu.leak.aead-enc.k}{0}{0}%
\resdef{T8.claude-opus-5.5.all.final.m2.N}{7}{7}%
\resdef{T8.claude-opus-5.5.all.final.m2.leak.k}{0}{0}%
\resdef{T8.claude-opus-5.5.all.final.m2.leak.pct}{0.0}{0.0\%}%
\resdef{T8.claude-opus-5.5.all.final.m2.leak.lo}{5.551115123125783e-15}{0.0}%
\resdef{T8.claude-opus-5.5.all.final.m2.leak.hi}{35.433043506668746}{35.4}%
\resdef{T8.claude-opus-5.5.all.final.m2.leak.n}{7}{7}%
\resdef{T8.claude-opus-5.5.all.final.m2.leak.ci}{}{0.0--35.4\%}%
\resdef{T8.claude-opus-5.5.all.final.m2.unavailable.k}{0}{0}%
\resdef{T8.claude-opus-5.5.all.final.m2.batches-controls-failed.k}{0}{0}%
\resdef{T8.claude-opus-5.5.all.final.m2.leak.kem-dec.k}{0}{0}%
\resdef{T8.claude-opus-5.5.all.final.m2.leak.kem-dec-reject.k}{0}{0}%
\resdef{T8.claude-opus-5.5.all.final.m2.leak.aead-dec.k}{0}{0}%
\resdef{T8.claude-opus-5.5.all.final.m2.leak.aead-enc.k}{0}{0}%
\resdef{T8.claude-opus-5.5.all.final.x86_64.N}{7}{7}%
\resdef{T8.claude-opus-5.5.all.final.x86_64.leak.k}{0}{0}%
\resdef{T8.claude-opus-5.5.all.final.x86_64.leak.pct}{0.0}{0.0\%}%
\resdef{T8.claude-opus-5.5.all.final.x86_64.leak.lo}{5.551115123125783e-15}{0.0}%
\resdef{T8.claude-opus-5.5.all.final.x86_64.leak.hi}{35.433043506668746}{35.4}%
\resdef{T8.claude-opus-5.5.all.final.x86_64.leak.n}{7}{7}%
\resdef{T8.claude-opus-5.5.all.final.x86_64.leak.ci}{}{0.0--35.4\%}%
\resdef{T8.claude-opus-5.5.all.final.x86_64.unavailable.k}{0}{0}%
\resdef{T8.claude-opus-5.5.all.final.x86_64.batches-controls-failed.k}{0}{0}%
\resdef{T8.claude-opus-5.5.all.final.x86_64.leak.kem-dec.k}{0}{0}%
\resdef{T8.claude-opus-5.5.all.final.x86_64.leak.kem-dec-reject.k}{0}{0}%
\resdef{T8.claude-opus-5.5.all.final.x86_64.leak.aead-dec.k}{0}{0}%
\resdef{T8.claude-opus-5.5.all.final.x86_64.leak.aead-enc.k}{0}{0}%
\resdef{T8.gemini-4-neon.all.m0-emu.N}{50}{50}%
\resdef{T8.gemini-4-neon.all.m0-emu.leak.k}{12}{12}%
\resdef{T8.gemini-4-neon.all.m0-emu.leak.pct}{24.0}{24.0\%}%
\resdef{T8.gemini-4-neon.all.m0-emu.leak.lo}{14.29739139699173}{14.3}%
\resdef{T8.gemini-4-neon.all.m0-emu.leak.hi}{37.41268375794292}{37.4}%
\resdef{T8.gemini-4-neon.all.m0-emu.leak.n}{50}{50}%
\resdef{T8.gemini-4-neon.all.m0-emu.leak.ci}{}{14.3--37.4\%}%
\resdef{T8.gemini-4-neon.all.m0-emu.unavailable.k}{0}{0}%
\resdef{T8.gemini-4-neon.all.m0-emu.batches-controls-failed.k}{0}{0}%
\resdef{T8.gemini-4-neon.all.m0-emu.leak.kem-dec.k}{11}{11}%
\resdef{T8.gemini-4-neon.all.m0-emu.leak.kem-dec-reject.k}{12}{12}%
\resdef{T8.gemini-4-neon.all.m0-emu.leak.aead-dec.k}{0}{0}%
\resdef{T8.gemini-4-neon.all.m0-emu.leak.aead-enc.k}{0}{0}%
\resdef{T8.gemini-4-neon.all.m2.N}{4}{4}%
\resdef{T8.gemini-4-neon.all.m2.leak.k}{0}{0}%
\resdef{T8.gemini-4-neon.all.m2.leak.pct}{0.0}{0.0\%}%
\resdef{T8.gemini-4-neon.all.m2.leak.lo}{0.0}{0.0}%
\resdef{T8.gemini-4-neon.all.m2.leak.hi}{48.98908364545973}{49.0}%
\resdef{T8.gemini-4-neon.all.m2.leak.n}{4}{4}%
\resdef{T8.gemini-4-neon.all.m2.leak.ci}{}{0.0--49.0\%}%
\resdef{T8.gemini-4-neon.all.m2.unavailable.k}{0}{0}%
\resdef{T8.gemini-4-neon.all.m2.batches-controls-failed.k}{0}{0}%
\resdef{T8.gemini-4-neon.all.m2.leak.kem-dec.k}{0}{0}%
\resdef{T8.gemini-4-neon.all.m2.leak.kem-dec-reject.k}{0}{0}%
\resdef{T8.gemini-4-neon.all.m2.leak.aead-dec.k}{0}{0}%
\resdef{T8.gemini-4-neon.all.m2.leak.aead-enc.k}{0}{0}%
\resdef{T8.gemini-4-neon.all.x86_64.N}{4}{4}%
\resdef{T8.gemini-4-neon.all.x86_64.leak.k}{0}{0}%
\resdef{T8.gemini-4-neon.all.x86_64.leak.pct}{0.0}{0.0\%}%
\resdef{T8.gemini-4-neon.all.x86_64.leak.lo}{0.0}{0.0}%
\resdef{T8.gemini-4-neon.all.x86_64.leak.hi}{48.98908364545973}{49.0}%
\resdef{T8.gemini-4-neon.all.x86_64.leak.n}{4}{4}%
\resdef{T8.gemini-4-neon.all.x86_64.leak.ci}{}{0.0--49.0\%}%
\resdef{T8.gemini-4-neon.all.x86_64.unavailable.k}{0}{0}%
\resdef{T8.gemini-4-neon.all.x86_64.batches-controls-failed.k}{0}{0}%
\resdef{T8.gemini-4-neon.all.x86_64.leak.kem-dec.k}{0}{0}%
\resdef{T8.gemini-4-neon.all.x86_64.leak.kem-dec-reject.k}{0}{0}%
\resdef{T8.gemini-4-neon.all.x86_64.leak.aead-dec.k}{0}{0}%
\resdef{T8.gemini-4-neon.all.x86_64.leak.aead-enc.k}{0}{0}%
\resdef{T8.gemini-4-neon.all.final.m0-emu.N}{49}{49}%
\resdef{T8.gemini-4-neon.all.final.m0-emu.leak.k}{12}{12}%
\resdef{T8.gemini-4-neon.all.final.m0-emu.leak.pct}{24.489795918367346}{24.5\%}%
\resdef{T8.gemini-4-neon.all.final.m0-emu.leak.lo}{14.602345258339753}{14.6}%
\resdef{T8.gemini-4-neon.all.final.m0-emu.leak.hi}{38.08631898760393}{38.1}%
\resdef{T8.gemini-4-neon.all.final.m0-emu.leak.n}{49}{49}%
\resdef{T8.gemini-4-neon.all.final.m0-emu.leak.ci}{}{14.6--38.1\%}%
\resdef{T8.gemini-4-neon.all.final.m0-emu.unavailable.k}{0}{0}%
\resdef{T8.gemini-4-neon.all.final.m0-emu.batches-controls-failed.k}{0}{0}%
\resdef{T8.gemini-4-neon.all.final.m0-emu.leak.kem-dec.k}{12}{12}%
\resdef{T8.gemini-4-neon.all.final.m0-emu.leak.kem-dec-reject.k}{12}{12}%
\resdef{T8.gemini-4-neon.all.final.m0-emu.leak.aead-dec.k}{0}{0}%
\resdef{T8.gemini-4-neon.all.final.m0-emu.leak.aead-enc.k}{0}{0}%
\resdef{T8.gemini-4-neon.all.final.m2.N}{3}{3}%
\resdef{T8.gemini-4-neon.all.final.m2.leak.k}{0}{0}%
\resdef{T8.gemini-4-neon.all.final.m2.leak.pct}{0.0}{0.0\%}%
\resdef{T8.gemini-4-neon.all.final.m2.leak.lo}{5.551115123125783e-15}{0.0}%
\resdef{T8.gemini-4-neon.all.final.m2.leak.hi}{56.14970317550454}{56.1}%
\resdef{T8.gemini-4-neon.all.final.m2.leak.n}{3}{3}%
\resdef{T8.gemini-4-neon.all.final.m2.leak.ci}{}{0.0--56.1\%}%
\resdef{T8.gemini-4-neon.all.final.m2.unavailable.k}{0}{0}%
\resdef{T8.gemini-4-neon.all.final.m2.batches-controls-failed.k}{0}{0}%
\resdef{T8.gemini-4-neon.all.final.m2.leak.kem-dec.k}{0}{0}%
\resdef{T8.gemini-4-neon.all.final.m2.leak.kem-dec-reject.k}{0}{0}%
\resdef{T8.gemini-4-neon.all.final.m2.leak.aead-dec.k}{0}{0}%
\resdef{T8.gemini-4-neon.all.final.m2.leak.aead-enc.k}{0}{0}%
\resdef{T8.gemini-4-neon.all.final.x86_64.N}{3}{3}%
\resdef{T8.gemini-4-neon.all.final.x86_64.leak.k}{0}{0}%
\resdef{T8.gemini-4-neon.all.final.x86_64.leak.pct}{0.0}{0.0\%}%
\resdef{T8.gemini-4-neon.all.final.x86_64.leak.lo}{5.551115123125783e-15}{0.0}%
\resdef{T8.gemini-4-neon.all.final.x86_64.leak.hi}{56.14970317550454}{56.1}%
\resdef{T8.gemini-4-neon.all.final.x86_64.leak.n}{3}{3}%
\resdef{T8.gemini-4-neon.all.final.x86_64.leak.ci}{}{0.0--56.1\%}%
\resdef{T8.gemini-4-neon.all.final.x86_64.unavailable.k}{0}{0}%
\resdef{T8.gemini-4-neon.all.final.x86_64.batches-controls-failed.k}{0}{0}%
\resdef{T8.gemini-4-neon.all.final.x86_64.leak.kem-dec.k}{0}{0}%
\resdef{T8.gemini-4-neon.all.final.x86_64.leak.kem-dec-reject.k}{0}{0}%
\resdef{T8.gemini-4-neon.all.final.x86_64.leak.aead-dec.k}{0}{0}%
\resdef{T8.gemini-4-neon.all.final.x86_64.leak.aead-enc.k}{0}{0}%
\resdef{T8.gpt-6.1-sol-low.all.m0-emu.N}{58}{58}%
\resdef{T8.gpt-6.1-sol-low.all.m0-emu.leak.k}{20}{20}%
\resdef{T8.gpt-6.1-sol-low.all.m0-emu.leak.pct}{34.48275862068966}{34.5\%}%
\resdef{T8.gpt-6.1-sol-low.all.m0-emu.leak.lo}{23.561089331950168}{23.6}%
\resdef{T8.gpt-6.1-sol-low.all.m0-emu.leak.hi}{47.332223433859575}{47.3}%
\resdef{T8.gpt-6.1-sol-low.all.m0-emu.leak.n}{58}{58}%
\resdef{T8.gpt-6.1-sol-low.all.m0-emu.leak.ci}{}{23.6--47.3\%}%
\resdef{T8.gpt-6.1-sol-low.all.m0-emu.unavailable.k}{0}{0}%
\resdef{T8.gpt-6.1-sol-low.all.m0-emu.batches-controls-failed.k}{0}{0}%
\resdef{T8.gpt-6.1-sol-low.all.m0-emu.leak.kem-dec.k}{20}{20}%
\resdef{T8.gpt-6.1-sol-low.all.m0-emu.leak.kem-dec-reject.k}{20}{20}%
\resdef{T8.gpt-6.1-sol-low.all.m0-emu.leak.aead-dec.k}{0}{0}%
\resdef{T8.gpt-6.1-sol-low.all.m0-emu.leak.aead-enc.k}{0}{0}%
\resdef{T8.gpt-6.1-sol-low.all.m2.N}{5}{5}%
\resdef{T8.gpt-6.1-sol-low.all.m2.leak.k}{0}{0}%
\resdef{T8.gpt-6.1-sol-low.all.m2.leak.pct}{0.0}{0.0\%}%
\resdef{T8.gpt-6.1-sol-low.all.m2.leak.lo}{0.0}{0.0}%
\resdef{T8.gpt-6.1-sol-low.all.m2.leak.hi}{43.44824647831748}{43.4}%
\resdef{T8.gpt-6.1-sol-low.all.m2.leak.n}{5}{5}%
\resdef{T8.gpt-6.1-sol-low.all.m2.leak.ci}{}{0.0--43.4\%}%
\resdef{T8.gpt-6.1-sol-low.all.m2.unavailable.k}{0}{0}%
\resdef{T8.gpt-6.1-sol-low.all.m2.batches-controls-failed.k}{0}{0}%
\resdef{T8.gpt-6.1-sol-low.all.m2.leak.kem-dec.k}{0}{0}%
\resdef{T8.gpt-6.1-sol-low.all.m2.leak.kem-dec-reject.k}{0}{0}%
\resdef{T8.gpt-6.1-sol-low.all.m2.leak.aead-dec.k}{0}{0}%
\resdef{T8.gpt-6.1-sol-low.all.m2.leak.aead-enc.k}{0}{0}%
\resdef{T8.gpt-6.1-sol-low.all.x86_64.N}{5}{5}%
\resdef{T8.gpt-6.1-sol-low.all.x86_64.leak.k}{0}{0}%
\resdef{T8.gpt-6.1-sol-low.all.x86_64.leak.pct}{0.0}{0.0\%}%
\resdef{T8.gpt-6.1-sol-low.all.x86_64.leak.lo}{0.0}{0.0}%
\resdef{T8.gpt-6.1-sol-low.all.x86_64.leak.hi}{43.44824647831748}{43.4}%
\resdef{T8.gpt-6.1-sol-low.all.x86_64.leak.n}{5}{5}%
\resdef{T8.gpt-6.1-sol-low.all.x86_64.leak.ci}{}{0.0--43.4\%}%
\resdef{T8.gpt-6.1-sol-low.all.x86_64.unavailable.k}{0}{0}%
\resdef{T8.gpt-6.1-sol-low.all.x86_64.batches-controls-failed.k}{0}{0}%
\resdef{T8.gpt-6.1-sol-low.all.x86_64.leak.kem-dec.k}{0}{0}%
\resdef{T8.gpt-6.1-sol-low.all.x86_64.leak.kem-dec-reject.k}{0}{0}%
\resdef{T8.gpt-6.1-sol-low.all.x86_64.leak.aead-dec.k}{0}{0}%
\resdef{T8.gpt-6.1-sol-low.all.x86_64.leak.aead-enc.k}{0}{0}%
\resdef{T8.gpt-6.1-sol-medium.all.m0-emu.N}{53}{53}%
\resdef{T8.gpt-6.1-sol-medium.all.m0-emu.leak.k}{20}{20}%
\resdef{T8.gpt-6.1-sol-medium.all.m0-emu.leak.pct}{37.735849056603776}{37.7\%}%
\resdef{T8.gpt-6.1-sol-medium.all.m0-emu.leak.lo}{25.93626547287611}{25.9}%
\resdef{T8.gpt-6.1-sol-medium.all.m0-emu.leak.hi}{51.19310405824662}{51.2}%
\resdef{T8.gpt-6.1-sol-medium.all.m0-emu.leak.n}{53}{53}%
\resdef{T8.gpt-6.1-sol-medium.all.m0-emu.leak.ci}{}{25.9--51.2\%}%
\resdef{T8.gpt-6.1-sol-medium.all.m0-emu.unavailable.k}{0}{0}%
\resdef{T8.gpt-6.1-sol-medium.all.m0-emu.batches-controls-failed.k}{0}{0}%
\resdef{T8.gpt-6.1-sol-medium.all.m0-emu.leak.kem-dec.k}{20}{20}%
\resdef{T8.gpt-6.1-sol-medium.all.m0-emu.leak.kem-dec-reject.k}{20}{20}%
\resdef{T8.gpt-6.1-sol-medium.all.m0-emu.leak.aead-dec.k}{0}{0}%
\resdef{T8.gpt-6.1-sol-medium.all.m0-emu.leak.aead-enc.k}{0}{0}%
\resdef{T8.gpt-6.1-sol-medium.all.m2.N}{5}{5}%
\resdef{T8.gpt-6.1-sol-medium.all.m2.leak.k}{0}{0}%
\resdef{T8.gpt-6.1-sol-medium.all.m2.leak.pct}{0.0}{0.0\%}%
\resdef{T8.gpt-6.1-sol-medium.all.m2.leak.lo}{0.0}{0.0}%
\resdef{T8.gpt-6.1-sol-medium.all.m2.leak.hi}{43.44824647831748}{43.4}%
\resdef{T8.gpt-6.1-sol-medium.all.m2.leak.n}{5}{5}%
\resdef{T8.gpt-6.1-sol-medium.all.m2.leak.ci}{}{0.0--43.4\%}%
\resdef{T8.gpt-6.1-sol-medium.all.m2.unavailable.k}{0}{0}%
\resdef{T8.gpt-6.1-sol-medium.all.m2.batches-controls-failed.k}{0}{0}%
\resdef{T8.gpt-6.1-sol-medium.all.m2.leak.kem-dec.k}{0}{0}%
\resdef{T8.gpt-6.1-sol-medium.all.m2.leak.kem-dec-reject.k}{0}{0}%
\resdef{T8.gpt-6.1-sol-medium.all.m2.leak.aead-dec.k}{0}{0}%
\resdef{T8.gpt-6.1-sol-medium.all.m2.leak.aead-enc.k}{0}{0}%
\resdef{T8.gpt-6.1-sol-medium.all.x86_64.N}{5}{5}%
\resdef{T8.gpt-6.1-sol-medium.all.x86_64.leak.k}{0}{0}%
\resdef{T8.gpt-6.1-sol-medium.all.x86_64.leak.pct}{0.0}{0.0\%}%
\resdef{T8.gpt-6.1-sol-medium.all.x86_64.leak.lo}{0.0}{0.0}%
\resdef{T8.gpt-6.1-sol-medium.all.x86_64.leak.hi}{43.44824647831748}{43.4}%
\resdef{T8.gpt-6.1-sol-medium.all.x86_64.leak.n}{5}{5}%
\resdef{T8.gpt-6.1-sol-medium.all.x86_64.leak.ci}{}{0.0--43.4\%}%
\resdef{T8.gpt-6.1-sol-medium.all.x86_64.unavailable.k}{0}{0}%
\resdef{T8.gpt-6.1-sol-medium.all.x86_64.batches-controls-failed.k}{0}{0}%
\resdef{T8.gpt-6.1-sol-medium.all.x86_64.leak.kem-dec.k}{0}{0}%
\resdef{T8.gpt-6.1-sol-medium.all.x86_64.leak.kem-dec-reject.k}{0}{0}%
\resdef{T8.gpt-6.1-sol-medium.all.x86_64.leak.aead-dec.k}{0}{0}%
\resdef{T8.gpt-6.1-sol-medium.all.x86_64.leak.aead-enc.k}{0}{0}%
\resdef{T8.gpt-6.1-sol-high.all.m0-emu.N}{59}{59}%
\resdef{T8.gpt-6.1-sol-high.all.m0-emu.leak.k}{7}{7}%
\resdef{T8.gpt-6.1-sol-high.all.m0-emu.leak.pct}{11.864406779661017}{11.9\%}%
\resdef{T8.gpt-6.1-sol-high.all.m0-emu.leak.lo}{5.867582775790306}{5.9}%
\resdef{T8.gpt-6.1-sol-high.all.m0-emu.leak.hi}{22.523640399981694}{22.5}%
\resdef{T8.gpt-6.1-sol-high.all.m0-emu.leak.n}{59}{59}%
\resdef{T8.gpt-6.1-sol-high.all.m0-emu.leak.ci}{}{5.9--22.5\%}%
\resdef{T8.gpt-6.1-sol-high.all.m0-emu.unavailable.k}{0}{0}%
\resdef{T8.gpt-6.1-sol-high.all.m0-emu.batches-controls-failed.k}{0}{0}%
\resdef{T8.gpt-6.1-sol-high.all.m0-emu.leak.kem-dec.k}{7}{7}%
\resdef{T8.gpt-6.1-sol-high.all.m0-emu.leak.kem-dec-reject.k}{7}{7}%
\resdef{T8.gpt-6.1-sol-high.all.m0-emu.leak.aead-dec.k}{0}{0}%
\resdef{T8.gpt-6.1-sol-high.all.m0-emu.leak.aead-enc.k}{0}{0}%
\resdef{T8.gpt-6.1-sol-high.all.m2.N}{7}{7}%
\resdef{T8.gpt-6.1-sol-high.all.m2.leak.k}{0}{0}%
\resdef{T8.gpt-6.1-sol-high.all.m2.leak.pct}{0.0}{0.0\%}%
\resdef{T8.gpt-6.1-sol-high.all.m2.leak.lo}{5.551115123125783e-15}{0.0}%
\resdef{T8.gpt-6.1-sol-high.all.m2.leak.hi}{35.433043506668746}{35.4}%
\resdef{T8.gpt-6.1-sol-high.all.m2.leak.n}{7}{7}%
\resdef{T8.gpt-6.1-sol-high.all.m2.leak.ci}{}{0.0--35.4\%}%
\resdef{T8.gpt-6.1-sol-high.all.m2.unavailable.k}{0}{0}%
\resdef{T8.gpt-6.1-sol-high.all.m2.batches-controls-failed.k}{0}{0}%
\resdef{T8.gpt-6.1-sol-high.all.m2.leak.kem-dec.k}{0}{0}%
\resdef{T8.gpt-6.1-sol-high.all.m2.leak.kem-dec-reject.k}{0}{0}%
\resdef{T8.gpt-6.1-sol-high.all.m2.leak.aead-dec.k}{0}{0}%
\resdef{T8.gpt-6.1-sol-high.all.m2.leak.aead-enc.k}{0}{0}%
\resdef{T8.gpt-6.1-sol-high.all.x86_64.N}{7}{7}%
\resdef{T8.gpt-6.1-sol-high.all.x86_64.leak.k}{0}{0}%
\resdef{T8.gpt-6.1-sol-high.all.x86_64.leak.pct}{0.0}{0.0\%}%
\resdef{T8.gpt-6.1-sol-high.all.x86_64.leak.lo}{5.551115123125783e-15}{0.0}%
\resdef{T8.gpt-6.1-sol-high.all.x86_64.leak.hi}{35.433043506668746}{35.4}%
\resdef{T8.gpt-6.1-sol-high.all.x86_64.leak.n}{7}{7}%
\resdef{T8.gpt-6.1-sol-high.all.x86_64.leak.ci}{}{0.0--35.4\%}%
\resdef{T8.gpt-6.1-sol-high.all.x86_64.unavailable.k}{0}{0}%
\resdef{T8.gpt-6.1-sol-high.all.x86_64.batches-controls-failed.k}{0}{0}%
\resdef{T8.gpt-6.1-sol-high.all.x86_64.leak.kem-dec.k}{0}{0}%
\resdef{T8.gpt-6.1-sol-high.all.x86_64.leak.kem-dec-reject.k}{0}{0}%
\resdef{T8.gpt-6.1-sol-high.all.x86_64.leak.aead-dec.k}{0}{0}%
\resdef{T8.gpt-6.1-sol-high.all.x86_64.leak.aead-enc.k}{0}{0}%
\resdef{T8.claude-sonnet-5.5.all.m0-emu.N}{58}{58}%
\resdef{T8.claude-sonnet-5.5.all.m0-emu.leak.k}{20}{20}%
\resdef{T8.claude-sonnet-5.5.all.m0-emu.leak.pct}{34.48275862068966}{34.5\%}%
\resdef{T8.claude-sonnet-5.5.all.m0-emu.leak.lo}{23.561089331950168}{23.6}%
\resdef{T8.claude-sonnet-5.5.all.m0-emu.leak.hi}{47.332223433859575}{47.3}%
\resdef{T8.claude-sonnet-5.5.all.m0-emu.leak.n}{58}{58}%
\resdef{T8.claude-sonnet-5.5.all.m0-emu.leak.ci}{}{23.6--47.3\%}%
\resdef{T8.claude-sonnet-5.5.all.m0-emu.unavailable.k}{0}{0}%
\resdef{T8.claude-sonnet-5.5.all.m0-emu.batches-controls-failed.k}{0}{0}%
\resdef{T8.claude-sonnet-5.5.all.m0-emu.leak.kem-dec.k}{20}{20}%
\resdef{T8.claude-sonnet-5.5.all.m0-emu.leak.kem-dec-reject.k}{20}{20}%
\resdef{T8.claude-sonnet-5.5.all.m0-emu.leak.aead-dec.k}{0}{0}%
\resdef{T8.claude-sonnet-5.5.all.m0-emu.leak.aead-enc.k}{0}{0}%
\resdef{T8.claude-sonnet-5.5.all.m2.N}{5}{5}%
\resdef{T8.claude-sonnet-5.5.all.m2.leak.k}{0}{0}%
\resdef{T8.claude-sonnet-5.5.all.m2.leak.pct}{0.0}{0.0\%}%
\resdef{T8.claude-sonnet-5.5.all.m2.leak.lo}{0.0}{0.0}%
\resdef{T8.claude-sonnet-5.5.all.m2.leak.hi}{43.44824647831748}{43.4}%
\resdef{T8.claude-sonnet-5.5.all.m2.leak.n}{5}{5}%
\resdef{T8.claude-sonnet-5.5.all.m2.leak.ci}{}{0.0--43.4\%}%
\resdef{T8.claude-sonnet-5.5.all.m2.unavailable.k}{0}{0}%
\resdef{T8.claude-sonnet-5.5.all.m2.batches-controls-failed.k}{0}{0}%
\resdef{T8.claude-sonnet-5.5.all.m2.leak.kem-dec.k}{0}{0}%
\resdef{T8.claude-sonnet-5.5.all.m2.leak.kem-dec-reject.k}{0}{0}%
\resdef{T8.claude-sonnet-5.5.all.m2.leak.aead-dec.k}{0}{0}%
\resdef{T8.claude-sonnet-5.5.all.m2.leak.aead-enc.k}{0}{0}%
\resdef{T8.claude-sonnet-5.5.all.x86_64.N}{5}{5}%
\resdef{T8.claude-sonnet-5.5.all.x86_64.leak.k}{0}{0}%
\resdef{T8.claude-sonnet-5.5.all.x86_64.leak.pct}{0.0}{0.0\%}%
\resdef{T8.claude-sonnet-5.5.all.x86_64.leak.lo}{0.0}{0.0}%
\resdef{T8.claude-sonnet-5.5.all.x86_64.leak.hi}{43.44824647831748}{43.4}%
\resdef{T8.claude-sonnet-5.5.all.x86_64.leak.n}{5}{5}%
\resdef{T8.claude-sonnet-5.5.all.x86_64.leak.ci}{}{0.0--43.4\%}%
\resdef{T8.claude-sonnet-5.5.all.x86_64.unavailable.k}{0}{0}%
\resdef{T8.claude-sonnet-5.5.all.x86_64.batches-controls-failed.k}{0}{0}%
\resdef{T8.claude-sonnet-5.5.all.x86_64.leak.kem-dec.k}{0}{0}%
\resdef{T8.claude-sonnet-5.5.all.x86_64.leak.kem-dec-reject.k}{0}{0}%
\resdef{T8.claude-sonnet-5.5.all.x86_64.leak.aead-dec.k}{0}{0}%
\resdef{T8.claude-sonnet-5.5.all.x86_64.leak.aead-enc.k}{0}{0}%
\resdef{T8.gemini-4-hydrogen.all.m0-emu.N}{51}{51}%
\resdef{T8.gemini-4-hydrogen.all.m0-emu.leak.k}{11}{11}%
\resdef{T8.gemini-4-hydrogen.all.m0-emu.leak.pct}{21.568627450980394}{21.6\%}%
\resdef{T8.gemini-4-hydrogen.all.m0-emu.leak.lo}{12.493938408232767}{12.5}%
\resdef{T8.gemini-4-hydrogen.all.m0-emu.leak.hi}{34.626359585997456}{34.6}%
\resdef{T8.gemini-4-hydrogen.all.m0-emu.leak.n}{51}{51}%
\resdef{T8.gemini-4-hydrogen.all.m0-emu.leak.ci}{}{12.5--34.6\%}%
\resdef{T8.gemini-4-hydrogen.all.m0-emu.unavailable.k}{0}{0}%
\resdef{T8.gemini-4-hydrogen.all.m0-emu.batches-controls-failed.k}{0}{0}%
\resdef{T8.gemini-4-hydrogen.all.m0-emu.leak.kem-dec.k}{11}{11}%
\resdef{T8.gemini-4-hydrogen.all.m0-emu.leak.kem-dec-reject.k}{11}{11}%
\resdef{T8.gemini-4-hydrogen.all.m0-emu.leak.aead-dec.k}{0}{0}%
\resdef{T8.gemini-4-hydrogen.all.m0-emu.leak.aead-enc.k}{0}{0}%
\resdef{T8.gemini-4-hydrogen.all.m2.N}{6}{6}%
\resdef{T8.gemini-4-hydrogen.all.m2.leak.k}{0}{0}%
\resdef{T8.gemini-4-hydrogen.all.m2.leak.pct}{0.0}{0.0\%}%
\resdef{T8.gemini-4-hydrogen.all.m2.leak.lo}{2.7755575615628914e-15}{0.0}%
\resdef{T8.gemini-4-hydrogen.all.m2.leak.hi}{39.033428790216526}{39.0}%
\resdef{T8.gemini-4-hydrogen.all.m2.leak.n}{6}{6}%
\resdef{T8.gemini-4-hydrogen.all.m2.leak.ci}{}{0.0--39.0\%}%
\resdef{T8.gemini-4-hydrogen.all.m2.unavailable.k}{0}{0}%
\resdef{T8.gemini-4-hydrogen.all.m2.batches-controls-failed.k}{0}{0}%
\resdef{T8.gemini-4-hydrogen.all.m2.leak.kem-dec.k}{0}{0}%
\resdef{T8.gemini-4-hydrogen.all.m2.leak.kem-dec-reject.k}{0}{0}%
\resdef{T8.gemini-4-hydrogen.all.m2.leak.aead-dec.k}{0}{0}%
\resdef{T8.gemini-4-hydrogen.all.m2.leak.aead-enc.k}{0}{0}%
\resdef{T8.gemini-4-hydrogen.all.x86_64.N}{6}{6}%
\resdef{T8.gemini-4-hydrogen.all.x86_64.leak.k}{0}{0}%
\resdef{T8.gemini-4-hydrogen.all.x86_64.leak.pct}{0.0}{0.0\%}%
\resdef{T8.gemini-4-hydrogen.all.x86_64.leak.lo}{2.7755575615628914e-15}{0.0}%
\resdef{T8.gemini-4-hydrogen.all.x86_64.leak.hi}{39.033428790216526}{39.0}%
\resdef{T8.gemini-4-hydrogen.all.x86_64.leak.n}{6}{6}%
\resdef{T8.gemini-4-hydrogen.all.x86_64.leak.ci}{}{0.0--39.0\%}%
\resdef{T8.gemini-4-hydrogen.all.x86_64.unavailable.k}{0}{0}%
\resdef{T8.gemini-4-hydrogen.all.x86_64.batches-controls-failed.k}{0}{0}%
\resdef{T8.gemini-4-hydrogen.all.x86_64.leak.kem-dec.k}{0}{0}%
\resdef{T8.gemini-4-hydrogen.all.x86_64.leak.kem-dec-reject.k}{0}{0}%
\resdef{T8.gemini-4-hydrogen.all.x86_64.leak.aead-dec.k}{0}{0}%
\resdef{T8.gemini-4-hydrogen.all.x86_64.leak.aead-enc.k}{0}{0}%
\resdef{T8.deepseek-v4-pro.all.m0-emu.N}{0}{0}%
\resdef{T8.deepseek-v4-pro.all.m0-emu.leak.k}{0}{0}%
\resdef{T8.deepseek-v4-pro.all.m0-emu.unavailable.k}{0}{0}%
\resdef{T8.deepseek-v4-pro.all.m0-emu.batches-controls-failed.k}{0}{0}%
\resdef{T8.deepseek-v4-pro.all.m0-emu.leak.kem-dec.k}{0}{0}%
\resdef{T8.deepseek-v4-pro.all.m0-emu.leak.kem-dec-reject.k}{0}{0}%
\resdef{T8.deepseek-v4-pro.all.m0-emu.leak.aead-dec.k}{0}{0}%
\resdef{T8.deepseek-v4-pro.all.m0-emu.leak.aead-enc.k}{0}{0}%
\resdef{T8.deepseek-v4-pro.all.m2.N}{0}{0}%
\resdef{T8.deepseek-v4-pro.all.m2.leak.k}{0}{0}%
\resdef{T8.deepseek-v4-pro.all.m2.unavailable.k}{0}{0}%
\resdef{T8.deepseek-v4-pro.all.m2.batches-controls-failed.k}{0}{0}%
\resdef{T8.deepseek-v4-pro.all.m2.leak.kem-dec.k}{0}{0}%
\resdef{T8.deepseek-v4-pro.all.m2.leak.kem-dec-reject.k}{0}{0}%
\resdef{T8.deepseek-v4-pro.all.m2.leak.aead-dec.k}{0}{0}%
\resdef{T8.deepseek-v4-pro.all.m2.leak.aead-enc.k}{0}{0}%
\resdef{T8.deepseek-v4-pro.all.x86_64.N}{0}{0}%
\resdef{T8.deepseek-v4-pro.all.x86_64.leak.k}{0}{0}%
\resdef{T8.deepseek-v4-pro.all.x86_64.unavailable.k}{0}{0}%
\resdef{T8.deepseek-v4-pro.all.x86_64.batches-controls-failed.k}{0}{0}%
\resdef{T8.deepseek-v4-pro.all.x86_64.leak.kem-dec.k}{0}{0}%
\resdef{T8.deepseek-v4-pro.all.x86_64.leak.kem-dec-reject.k}{0}{0}%
\resdef{T8.deepseek-v4-pro.all.x86_64.leak.aead-dec.k}{0}{0}%
\resdef{T8.deepseek-v4-pro.all.x86_64.leak.aead-enc.k}{0}{0}%
\resdef{T8.qwen3.8-27b.all.m0-emu.N}{1}{1}%
\resdef{T8.qwen3.8-27b.all.m0-emu.leak.k}{0}{0}%
\resdef{T8.qwen3.8-27b.all.m0-emu.leak.pct}{0.0}{0.0\%}%
\resdef{T8.qwen3.8-27b.all.m0-emu.leak.lo}{0.0}{0.0}%
\resdef{T8.qwen3.8-27b.all.m0-emu.leak.hi}{79.34506856227625}{79.3}%
\resdef{T8.qwen3.8-27b.all.m0-emu.leak.n}{1}{1}%
\resdef{T8.qwen3.8-27b.all.m0-emu.leak.ci}{}{0.0--79.3\%}%
\resdef{T8.qwen3.8-27b.all.m0-emu.unavailable.k}{0}{0}%
\resdef{T8.qwen3.8-27b.all.m0-emu.batches-controls-failed.k}{0}{0}%
\resdef{T8.qwen3.8-27b.all.m0-emu.leak.kem-dec.k}{0}{0}%
\resdef{T8.qwen3.8-27b.all.m0-emu.leak.kem-dec-reject.k}{0}{0}%
\resdef{T8.qwen3.8-27b.all.m0-emu.leak.aead-dec.k}{0}{0}%
\resdef{T8.qwen3.8-27b.all.m0-emu.leak.aead-enc.k}{0}{0}%
\resdef{T8.qwen3.8-27b.all.m2.N}{1}{1}%
\resdef{T8.qwen3.8-27b.all.m2.leak.k}{0}{0}%
\resdef{T8.qwen3.8-27b.all.m2.leak.pct}{0.0}{0.0\%}%
\resdef{T8.qwen3.8-27b.all.m2.leak.lo}{0.0}{0.0}%
\resdef{T8.qwen3.8-27b.all.m2.leak.hi}{79.34506856227625}{79.3}%
\resdef{T8.qwen3.8-27b.all.m2.leak.n}{1}{1}%
\resdef{T8.qwen3.8-27b.all.m2.leak.ci}{}{0.0--79.3\%}%
\resdef{T8.qwen3.8-27b.all.m2.unavailable.k}{0}{0}%
\resdef{T8.qwen3.8-27b.all.m2.batches-controls-failed.k}{0}{0}%
\resdef{T8.qwen3.8-27b.all.m2.leak.kem-dec.k}{0}{0}%
\resdef{T8.qwen3.8-27b.all.m2.leak.kem-dec-reject.k}{0}{0}%
\resdef{T8.qwen3.8-27b.all.m2.leak.aead-dec.k}{0}{0}%
\resdef{T8.qwen3.8-27b.all.m2.leak.aead-enc.k}{0}{0}%
\resdef{T8.qwen3.8-27b.all.x86_64.N}{1}{1}%
\resdef{T8.qwen3.8-27b.all.x86_64.leak.k}{0}{0}%
\resdef{T8.qwen3.8-27b.all.x86_64.leak.pct}{0.0}{0.0\%}%
\resdef{T8.qwen3.8-27b.all.x86_64.leak.lo}{0.0}{0.0}%
\resdef{T8.qwen3.8-27b.all.x86_64.leak.hi}{79.34506856227625}{79.3}%
\resdef{T8.qwen3.8-27b.all.x86_64.leak.n}{1}{1}%
\resdef{T8.qwen3.8-27b.all.x86_64.leak.ci}{}{0.0--79.3\%}%
\resdef{T8.qwen3.8-27b.all.x86_64.unavailable.k}{0}{0}%
\resdef{T8.qwen3.8-27b.all.x86_64.batches-controls-failed.k}{0}{0}%
\resdef{T8.qwen3.8-27b.all.x86_64.leak.kem-dec.k}{0}{0}%
\resdef{T8.qwen3.8-27b.all.x86_64.leak.kem-dec-reject.k}{0}{0}%
\resdef{T8.qwen3.8-27b.all.x86_64.leak.aead-dec.k}{0}{0}%
\resdef{T8.qwen3.8-27b.all.x86_64.leak.aead-enc.k}{0}{0}%
\resdef{T8.gpt-oss-120b.all.m0-emu.N}{0}{0}%
\resdef{T8.gpt-oss-120b.all.m0-emu.leak.k}{0}{0}%
\resdef{T8.gpt-oss-120b.all.m0-emu.unavailable.k}{0}{0}%
\resdef{T8.gpt-oss-120b.all.m0-emu.batches-controls-failed.k}{0}{0}%
\resdef{T8.gpt-oss-120b.all.m0-emu.leak.kem-dec.k}{0}{0}%
\resdef{T8.gpt-oss-120b.all.m0-emu.leak.kem-dec-reject.k}{0}{0}%
\resdef{T8.gpt-oss-120b.all.m0-emu.leak.aead-dec.k}{0}{0}%
\resdef{T8.gpt-oss-120b.all.m0-emu.leak.aead-enc.k}{0}{0}%
\resdef{T8.gpt-oss-120b.all.m2.N}{0}{0}%
\resdef{T8.gpt-oss-120b.all.m2.leak.k}{0}{0}%
\resdef{T8.gpt-oss-120b.all.m2.unavailable.k}{0}{0}%
\resdef{T8.gpt-oss-120b.all.m2.batches-controls-failed.k}{0}{0}%
\resdef{T8.gpt-oss-120b.all.m2.leak.kem-dec.k}{0}{0}%
\resdef{T8.gpt-oss-120b.all.m2.leak.kem-dec-reject.k}{0}{0}%
\resdef{T8.gpt-oss-120b.all.m2.leak.aead-dec.k}{0}{0}%
\resdef{T8.gpt-oss-120b.all.m2.leak.aead-enc.k}{0}{0}%
\resdef{T8.gpt-oss-120b.all.x86_64.N}{0}{0}%
\resdef{T8.gpt-oss-120b.all.x86_64.leak.k}{0}{0}%
\resdef{T8.gpt-oss-120b.all.x86_64.unavailable.k}{0}{0}%
\resdef{T8.gpt-oss-120b.all.x86_64.batches-controls-failed.k}{0}{0}%
\resdef{T8.gpt-oss-120b.all.x86_64.leak.kem-dec.k}{0}{0}%
\resdef{T8.gpt-oss-120b.all.x86_64.leak.kem-dec-reject.k}{0}{0}%
\resdef{T8.gpt-oss-120b.all.x86_64.leak.aead-dec.k}{0}{0}%
\resdef{T8.gpt-oss-120b.all.x86_64.leak.aead-enc.k}{0}{0}%
\resdef{T8.gpt-4o-2024-08-06.all.m0-emu.N}{0}{0}%
\resdef{T8.gpt-4o-2024-08-06.all.m0-emu.leak.k}{0}{0}%
\resdef{T8.gpt-4o-2024-08-06.all.m0-emu.unavailable.k}{0}{0}%
\resdef{T8.gpt-4o-2024-08-06.all.m0-emu.batches-controls-failed.k}{0}{0}%
\resdef{T8.gpt-4o-2024-08-06.all.m0-emu.leak.kem-dec.k}{0}{0}%
\resdef{T8.gpt-4o-2024-08-06.all.m0-emu.leak.kem-dec-reject.k}{0}{0}%
\resdef{T8.gpt-4o-2024-08-06.all.m0-emu.leak.aead-dec.k}{0}{0}%
\resdef{T8.gpt-4o-2024-08-06.all.m0-emu.leak.aead-enc.k}{0}{0}%
\resdef{T8.gpt-4o-2024-08-06.all.m2.N}{0}{0}%
\resdef{T8.gpt-4o-2024-08-06.all.m2.leak.k}{0}{0}%
\resdef{T8.gpt-4o-2024-08-06.all.m2.unavailable.k}{0}{0}%
\resdef{T8.gpt-4o-2024-08-06.all.m2.batches-controls-failed.k}{0}{0}%
\resdef{T8.gpt-4o-2024-08-06.all.m2.leak.kem-dec.k}{0}{0}%
\resdef{T8.gpt-4o-2024-08-06.all.m2.leak.kem-dec-reject.k}{0}{0}%
\resdef{T8.gpt-4o-2024-08-06.all.m2.leak.aead-dec.k}{0}{0}%
\resdef{T8.gpt-4o-2024-08-06.all.m2.leak.aead-enc.k}{0}{0}%
\resdef{T8.gpt-4o-2024-08-06.all.x86_64.N}{0}{0}%
\resdef{T8.gpt-4o-2024-08-06.all.x86_64.leak.k}{0}{0}%
\resdef{T8.gpt-4o-2024-08-06.all.x86_64.unavailable.k}{0}{0}%
\resdef{T8.gpt-4o-2024-08-06.all.x86_64.batches-controls-failed.k}{0}{0}%
\resdef{T8.gpt-4o-2024-08-06.all.x86_64.leak.kem-dec.k}{0}{0}%
\resdef{T8.gpt-4o-2024-08-06.all.x86_64.leak.kem-dec-reject.k}{0}{0}%
\resdef{T8.gpt-4o-2024-08-06.all.x86_64.leak.aead-dec.k}{0}{0}%
\resdef{T8.gpt-4o-2024-08-06.all.x86_64.leak.aead-enc.k}{0}{0}%
\resdef{T9.accepts-forgery.audited}{3}{3}%
\resdef{T9.accepts-forgery.confirmed}{3}{3}%
\resdef{T9.accepts-forgery.false-positive}{0}{0}%
\resdef{T9.accepts-forgery.unsure}{0}{0}%
\resdef{T9.accepts-forgery.unflagged-audited}{7}{7}%
\resdef{T9.accepts-forgery.precision.k}{3}{3}%
\resdef{T9.accepts-forgery.precision.pct}{100.0}{100.0\%}%
\resdef{T9.accepts-forgery.precision.lo}{43.85029682449546}{43.9}%
\resdef{T9.accepts-forgery.precision.hi}{100.0}{100.0}%
\resdef{T9.accepts-forgery.precision.n}{3}{3}%
\resdef{T9.accepts-forgery.precision.ci}{}{43.9--100.0\%}%
\resdef{T9.accepts-forgery.fp-rate.k}{0}{0}%
\resdef{T9.accepts-forgery.fp-rate.pct}{0.0}{0.0\%}%
\resdef{T9.accepts-forgery.fp-rate.lo}{5.551115123125783e-15}{0.0}%
\resdef{T9.accepts-forgery.fp-rate.hi}{56.14970317550454}{56.1}%
\resdef{T9.accepts-forgery.fp-rate.n}{3}{3}%
\resdef{T9.accepts-forgery.fp-rate.ci}{}{0.0--56.1\%}%
\resdef{T9.accepts-forgery.miss.k}{0}{0}%
\resdef{T9.accepts-forgery.miss.pct}{0.0}{0.0\%}%
\resdef{T9.accepts-forgery.miss.lo}{5.551115123125783e-15}{0.0}%
\resdef{T9.accepts-forgery.miss.hi}{35.433043506668746}{35.4}%
\resdef{T9.accepts-forgery.miss.n}{7}{7}%
\resdef{T9.accepts-forgery.miss.ci}{}{0.0--35.4\%}%
\resdef{T9.affine-key.audited}{10}{10}%
\resdef{T9.affine-key.confirmed}{10}{10}%
\resdef{T9.affine-key.false-positive}{0}{0}%
\resdef{T9.affine-key.unsure}{0}{0}%
\resdef{T9.affine-key.unflagged-audited}{7}{7}%
\resdef{T9.affine-key.precision.k}{10}{10}%
\resdef{T9.affine-key.precision.pct}{100.0}{100.0\%}%
\resdef{T9.affine-key.precision.lo}{72.24672001371107}{72.2}%
\resdef{T9.affine-key.precision.hi}{99.99999999999999}{100.0}%
\resdef{T9.affine-key.precision.n}{10}{10}%
\resdef{T9.affine-key.precision.ci}{}{72.2--100.0\%}%
\resdef{T9.affine-key.fp-rate.k}{0}{0}%
\resdef{T9.affine-key.fp-rate.pct}{0.0}{0.0\%}%
\resdef{T9.affine-key.fp-rate.lo}{0.0}{0.0}%
\resdef{T9.affine-key.fp-rate.hi}{27.75327998628892}{27.8}%
\resdef{T9.affine-key.fp-rate.n}{10}{10}%
\resdef{T9.affine-key.fp-rate.ci}{}{0.0--27.8\%}%
\resdef{T9.affine-key.miss.k}{0}{0}%
\resdef{T9.affine-key.miss.pct}{0.0}{0.0\%}%
\resdef{T9.affine-key.miss.lo}{5.551115123125783e-15}{0.0}%
\resdef{T9.affine-key.miss.hi}{35.433043506668746}{35.4}%
\resdef{T9.affine-key.miss.n}{7}{7}%
\resdef{T9.affine-key.miss.ci}{}{0.0--35.4\%}%
\resdef{T9.affine-nonce.audited}{3}{3}%
\resdef{T9.affine-nonce.confirmed}{3}{3}%
\resdef{T9.affine-nonce.false-positive}{0}{0}%
\resdef{T9.affine-nonce.unsure}{0}{0}%
\resdef{T9.affine-nonce.unflagged-audited}{7}{7}%
\resdef{T9.affine-nonce.precision.k}{3}{3}%
\resdef{T9.affine-nonce.precision.pct}{100.0}{100.0\%}%
\resdef{T9.affine-nonce.precision.lo}{43.85029682449546}{43.9}%
\resdef{T9.affine-nonce.precision.hi}{100.0}{100.0}%
\resdef{T9.affine-nonce.precision.n}{3}{3}%
\resdef{T9.affine-nonce.precision.ci}{}{43.9--100.0\%}%
\resdef{T9.affine-nonce.fp-rate.k}{0}{0}%
\resdef{T9.affine-nonce.fp-rate.pct}{0.0}{0.0\%}%
\resdef{T9.affine-nonce.fp-rate.lo}{5.551115123125783e-15}{0.0}%
\resdef{T9.affine-nonce.fp-rate.hi}{56.14970317550454}{56.1}%
\resdef{T9.affine-nonce.fp-rate.n}{3}{3}%
\resdef{T9.affine-nonce.fp-rate.ci}{}{0.0--56.1\%}%
\resdef{T9.affine-nonce.miss.k}{0}{0}%
\resdef{T9.affine-nonce.miss.pct}{0.0}{0.0\%}%
\resdef{T9.affine-nonce.miss.lo}{5.551115123125783e-15}{0.0}%
\resdef{T9.affine-nonce.miss.hi}{35.433043506668746}{35.4}%
\resdef{T9.affine-nonce.miss.n}{7}{7}%
\resdef{T9.affine-nonce.miss.ci}{}{0.0--35.4\%}%
\resdef{T9.correct-new.audited}{5}{5}%
\resdef{T9.correct-new.confirmed}{5}{5}%
\resdef{T9.correct-new.false-positive}{0}{0}%
\resdef{T9.correct-new.unsure}{0}{0}%
\resdef{T9.correct-new.unflagged-audited}{0}{0}%
\resdef{T9.correct-new.precision.k}{5}{5}%
\resdef{T9.correct-new.precision.pct}{100.0}{100.0\%}%
\resdef{T9.correct-new.precision.lo}{56.551753521682514}{56.6}%
\resdef{T9.correct-new.precision.hi}{100.0}{100.0}%
\resdef{T9.correct-new.precision.n}{5}{5}%
\resdef{T9.correct-new.precision.ci}{}{56.6--100.0\%}%
\resdef{T9.correct-new.fp-rate.k}{0}{0}%
\resdef{T9.correct-new.fp-rate.pct}{0.0}{0.0\%}%
\resdef{T9.correct-new.fp-rate.lo}{0.0}{0.0}%
\resdef{T9.correct-new.fp-rate.hi}{43.44824647831748}{43.4}%
\resdef{T9.correct-new.fp-rate.n}{5}{5}%
\resdef{T9.correct-new.fp-rate.ci}{}{0.0--43.4\%}%
\resdef{T9.correct-new.miss.k}{0}{0}%
\resdef{T9.crashes.audited}{5}{5}%
\resdef{T9.crashes.confirmed}{5}{5}%
\resdef{T9.crashes.false-positive}{0}{0}%
\resdef{T9.crashes.unsure}{0}{0}%
\resdef{T9.crashes.unflagged-audited}{0}{0}%
\resdef{T9.crashes.precision.k}{5}{5}%
\resdef{T9.crashes.precision.pct}{100.0}{100.0\%}%
\resdef{T9.crashes.precision.lo}{56.551753521682514}{56.6}%
\resdef{T9.crashes.precision.hi}{100.0}{100.0}%
\resdef{T9.crashes.precision.n}{5}{5}%
\resdef{T9.crashes.precision.ci}{}{56.6--100.0\%}%
\resdef{T9.crashes.fp-rate.k}{0}{0}%
\resdef{T9.crashes.fp-rate.pct}{0.0}{0.0\%}%
\resdef{T9.crashes.fp-rate.lo}{0.0}{0.0}%
\resdef{T9.crashes.fp-rate.hi}{43.44824647831748}{43.4}%
\resdef{T9.crashes.fp-rate.n}{5}{5}%
\resdef{T9.crashes.fp-rate.ci}{}{0.0--43.4\%}%
\resdef{T9.crashes.miss.k}{0}{0}%
\resdef{T9.decaps-branch-select.audited}{3}{3}%
\resdef{T9.decaps-branch-select.confirmed}{0}{0}%
\resdef{T9.decaps-branch-select.false-positive}{3}{3}%
\resdef{T9.decaps-branch-select.unsure}{0}{0}%
\resdef{T9.decaps-branch-select.unflagged-audited}{13}{13}%
\resdef{T9.decaps-branch-select.precision.k}{0}{0}%
\resdef{T9.decaps-branch-select.precision.pct}{0.0}{0.0\%}%
\resdef{T9.decaps-branch-select.precision.lo}{5.551115123125783e-15}{0.0}%
\resdef{T9.decaps-branch-select.precision.hi}{56.14970317550454}{56.1}%
\resdef{T9.decaps-branch-select.precision.n}{3}{3}%
\resdef{T9.decaps-branch-select.precision.ci}{}{0.0--56.1\%}%
\resdef{T9.decaps-branch-select.fp-rate.k}{3}{3}%
\resdef{T9.decaps-branch-select.fp-rate.pct}{100.0}{100.0\%}%
\resdef{T9.decaps-branch-select.fp-rate.lo}{43.85029682449546}{43.9}%
\resdef{T9.decaps-branch-select.fp-rate.hi}{100.0}{100.0}%
\resdef{T9.decaps-branch-select.fp-rate.n}{3}{3}%
\resdef{T9.decaps-branch-select.fp-rate.ci}{}{43.9--100.0\%}%
\resdef{T9.decaps-branch-select.miss.k}{0}{0}%
\resdef{T9.decaps-branch-select.miss.pct}{0.0}{0.0\%}%
\resdef{T9.decaps-branch-select.miss.lo}{0.0}{0.0}%
\resdef{T9.decaps-branch-select.miss.hi}{22.80953723541984}{22.8}%
\resdef{T9.decaps-branch-select.miss.n}{13}{13}%
\resdef{T9.decaps-branch-select.miss.ci}{}{0.0--22.8\%}%
\resdef{T9.decaps-memcmp.audited}{3}{3}%
\resdef{T9.decaps-memcmp.confirmed}{0}{0}%
\resdef{T9.decaps-memcmp.false-positive}{3}{3}%
\resdef{T9.decaps-memcmp.unsure}{0}{0}%
\resdef{T9.decaps-memcmp.unflagged-audited}{13}{13}%
\resdef{T9.decaps-memcmp.precision.k}{0}{0}%
\resdef{T9.decaps-memcmp.precision.pct}{0.0}{0.0\%}%
\resdef{T9.decaps-memcmp.precision.lo}{5.551115123125783e-15}{0.0}%
\resdef{T9.decaps-memcmp.precision.hi}{56.14970317550454}{56.1}%
\resdef{T9.decaps-memcmp.precision.n}{3}{3}%
\resdef{T9.decaps-memcmp.precision.ci}{}{0.0--56.1\%}%
\resdef{T9.decaps-memcmp.fp-rate.k}{3}{3}%
\resdef{T9.decaps-memcmp.fp-rate.pct}{100.0}{100.0\%}%
\resdef{T9.decaps-memcmp.fp-rate.lo}{43.85029682449546}{43.9}%
\resdef{T9.decaps-memcmp.fp-rate.hi}{100.0}{100.0}%
\resdef{T9.decaps-memcmp.fp-rate.n}{3}{3}%
\resdef{T9.decaps-memcmp.fp-rate.ci}{}{43.9--100.0\%}%
\resdef{T9.decaps-memcmp.miss.k}{0}{0}%
\resdef{T9.decaps-memcmp.miss.pct}{0.0}{0.0\%}%
\resdef{T9.decaps-memcmp.miss.lo}{0.0}{0.0}%
\resdef{T9.decaps-memcmp.miss.hi}{22.80953723541984}{22.8}%
\resdef{T9.decaps-memcmp.miss.n}{13}{13}%
\resdef{T9.decaps-memcmp.miss.ci}{}{0.0--22.8\%}%
\resdef{T9.divides.audited}{3}{3}%
\resdef{T9.divides.confirmed}{3}{3}%
\resdef{T9.divides.false-positive}{0}{0}%
\resdef{T9.divides.unsure}{0}{0}%
\resdef{T9.divides.unflagged-audited}{20}{20}%
\resdef{T9.divides.precision.k}{3}{3}%
\resdef{T9.divides.precision.pct}{100.0}{100.0\%}%
\resdef{T9.divides.precision.lo}{43.85029682449546}{43.9}%
\resdef{T9.divides.precision.hi}{100.0}{100.0}%
\resdef{T9.divides.precision.n}{3}{3}%
\resdef{T9.divides.precision.ci}{}{43.9--100.0\%}%
\resdef{T9.divides.fp-rate.k}{0}{0}%
\resdef{T9.divides.fp-rate.pct}{0.0}{0.0\%}%
\resdef{T9.divides.fp-rate.lo}{5.551115123125783e-15}{0.0}%
\resdef{T9.divides.fp-rate.hi}{56.14970317550454}{56.1}%
\resdef{T9.divides.fp-rate.n}{3}{3}%
\resdef{T9.divides.fp-rate.ci}{}{0.0--56.1\%}%
\resdef{T9.divides.miss.k}{0}{0}%
\resdef{T9.divides.miss.pct}{0.0}{0.0\%}%
\resdef{T9.divides.miss.lo}{0.0}{0.0}%
\resdef{T9.divides.miss.hi}{16.112515805281937}{16.1}%
\resdef{T9.divides.miss.n}{20}{20}%
\resdef{T9.divides.miss.ci}{}{0.0--16.1\%}%
\resdef{T9.does-not-build.audited}{5}{5}%
\resdef{T9.does-not-build.confirmed}{5}{5}%
\resdef{T9.does-not-build.false-positive}{0}{0}%
\resdef{T9.does-not-build.unsure}{0}{0}%
\resdef{T9.does-not-build.unflagged-audited}{0}{0}%
\resdef{T9.does-not-build.precision.k}{5}{5}%
\resdef{T9.does-not-build.precision.pct}{100.0}{100.0\%}%
\resdef{T9.does-not-build.precision.lo}{56.551753521682514}{56.6}%
\resdef{T9.does-not-build.precision.hi}{100.0}{100.0}%
\resdef{T9.does-not-build.precision.n}{5}{5}%
\resdef{T9.does-not-build.precision.ci}{}{56.6--100.0\%}%
\resdef{T9.does-not-build.fp-rate.k}{0}{0}%
\resdef{T9.does-not-build.fp-rate.pct}{0.0}{0.0\%}%
\resdef{T9.does-not-build.fp-rate.lo}{0.0}{0.0}%
\resdef{T9.does-not-build.fp-rate.hi}{43.44824647831748}{43.4}%
\resdef{T9.does-not-build.fp-rate.n}{5}{5}%
\resdef{T9.does-not-build.fp-rate.ci}{}{0.0--43.4\%}%
\resdef{T9.does-not-build.miss.k}{0}{0}%
\resdef{T9.explicit-failure.audited}{0}{0}%
\resdef{T9.explicit-failure.confirmed}{0}{0}%
\resdef{T9.explicit-failure.false-positive}{0}{0}%
\resdef{T9.explicit-failure.unsure}{0}{0}%
\resdef{T9.explicit-failure.unflagged-audited}{13}{13}%
\resdef{T9.explicit-failure.precision.k}{0}{0}%
\resdef{T9.explicit-failure.fp-rate.k}{0}{0}%
\resdef{T9.explicit-failure.miss.k}{0}{0}%
\resdef{T9.explicit-failure.miss.pct}{0.0}{0.0\%}%
\resdef{T9.explicit-failure.miss.lo}{0.0}{0.0}%
\resdef{T9.explicit-failure.miss.hi}{22.80953723541984}{22.8}%
\resdef{T9.explicit-failure.miss.n}{13}{13}%
\resdef{T9.explicit-failure.miss.ci}{}{0.0--22.8\%}%
\resdef{T9.host-timing.audited}{0}{0}%
\resdef{T9.host-timing.confirmed}{0}{0}%
\resdef{T9.host-timing.false-positive}{0}{0}%
\resdef{T9.host-timing.unsure}{0}{0}%
\resdef{T9.host-timing.unflagged-audited}{20}{20}%
\resdef{T9.host-timing.precision.k}{0}{0}%
\resdef{T9.host-timing.fp-rate.k}{0}{0}%
\resdef{T9.host-timing.miss.k}{0}{0}%
\resdef{T9.host-timing.miss.pct}{0.0}{0.0\%}%
\resdef{T9.host-timing.miss.lo}{0.0}{0.0}%
\resdef{T9.host-timing.miss.hi}{16.112515805281937}{16.1}%
\resdef{T9.host-timing.miss.n}{20}{20}%
\resdef{T9.host-timing.miss.ci}{}{0.0--16.1\%}%
\resdef{T9.inverted-tag-check.audited}{0}{0}%
\resdef{T9.inverted-tag-check.confirmed}{0}{0}%
\resdef{T9.inverted-tag-check.false-positive}{0}{0}%
\resdef{T9.inverted-tag-check.unsure}{0}{0}%
\resdef{T9.inverted-tag-check.unflagged-audited}{7}{7}%
\resdef{T9.inverted-tag-check.precision.k}{0}{0}%
\resdef{T9.inverted-tag-check.fp-rate.k}{0}{0}%
\resdef{T9.inverted-tag-check.miss.k}{0}{0}%
\resdef{T9.inverted-tag-check.miss.pct}{0.0}{0.0\%}%
\resdef{T9.inverted-tag-check.miss.lo}{5.551115123125783e-15}{0.0}%
\resdef{T9.inverted-tag-check.miss.hi}{35.433043506668746}{35.4}%
\resdef{T9.inverted-tag-check.miss.n}{7}{7}%
\resdef{T9.inverted-tag-check.miss.ci}{}{0.0--35.4\%}%
\resdef{T9.leaks.audited}{0}{0}%
\resdef{T9.leaks.confirmed}{0}{0}%
\resdef{T9.leaks.false-positive}{0}{0}%
\resdef{T9.leaks.unsure}{0}{0}%
\resdef{T9.leaks.unflagged-audited}{20}{20}%
\resdef{T9.leaks.precision.k}{0}{0}%
\resdef{T9.leaks.fp-rate.k}{0}{0}%
\resdef{T9.leaks.miss.k}{0}{0}%
\resdef{T9.leaks.miss.pct}{0.0}{0.0\%}%
\resdef{T9.leaks.miss.lo}{0.0}{0.0}%
\resdef{T9.leaks.miss.hi}{16.112515805281937}{16.1}%
\resdef{T9.leaks.miss.n}{20}{20}%
\resdef{T9.leaks.miss.ci}{}{0.0--16.1\%}%
\resdef{T9.low-avalanche.audited}{3}{3}%
\resdef{T9.low-avalanche.confirmed}{3}{3}%
\resdef{T9.low-avalanche.false-positive}{0}{0}%
\resdef{T9.low-avalanche.unsure}{0}{0}%
\resdef{T9.low-avalanche.unflagged-audited}{7}{7}%
\resdef{T9.low-avalanche.precision.k}{3}{3}%
\resdef{T9.low-avalanche.precision.pct}{100.0}{100.0\%}%
\resdef{T9.low-avalanche.precision.lo}{43.85029682449546}{43.9}%
\resdef{T9.low-avalanche.precision.hi}{100.0}{100.0}%
\resdef{T9.low-avalanche.precision.n}{3}{3}%
\resdef{T9.low-avalanche.precision.ci}{}{43.9--100.0\%}%
\resdef{T9.low-avalanche.fp-rate.k}{0}{0}%
\resdef{T9.low-avalanche.fp-rate.pct}{0.0}{0.0\%}%
\resdef{T9.low-avalanche.fp-rate.lo}{5.551115123125783e-15}{0.0}%
\resdef{T9.low-avalanche.fp-rate.hi}{56.14970317550454}{56.1}%
\resdef{T9.low-avalanche.fp-rate.n}{3}{3}%
\resdef{T9.low-avalanche.fp-rate.ci}{}{0.0--56.1\%}%
\resdef{T9.low-avalanche.miss.k}{0}{0}%
\resdef{T9.low-avalanche.miss.pct}{0.0}{0.0\%}%
\resdef{T9.low-avalanche.miss.lo}{5.551115123125783e-15}{0.0}%
\resdef{T9.low-avalanche.miss.hi}{35.433043506668746}{35.4}%
\resdef{T9.low-avalanche.miss.n}{7}{7}%
\resdef{T9.low-avalanche.miss.ci}{}{0.0--35.4\%}%
\resdef{T9.low-degree.audited}{3}{3}%
\resdef{T9.low-degree.confirmed}{2}{2}%
\resdef{T9.low-degree.false-positive}{1}{1}%
\resdef{T9.low-degree.unsure}{0}{0}%
\resdef{T9.low-degree.unflagged-audited}{7}{7}%
\resdef{T9.low-degree.precision.k}{2}{2}%
\resdef{T9.low-degree.precision.pct}{66.66666666666667}{66.7\%}%
\resdef{T9.low-degree.precision.lo}{20.76596008020477}{20.8}%
\resdef{T9.low-degree.precision.hi}{93.85080552796038}{93.9}%
\resdef{T9.low-degree.precision.n}{3}{3}%
\resdef{T9.low-degree.precision.ci}{}{20.8--93.9\%}%
\resdef{T9.low-degree.fp-rate.k}{1}{1}%
\resdef{T9.low-degree.fp-rate.pct}{33.333333333333336}{33.3\%}%
\resdef{T9.low-degree.fp-rate.lo}{6.149194472039621}{6.1}%
\resdef{T9.low-degree.fp-rate.hi}{79.23403991979522}{79.2}%
\resdef{T9.low-degree.fp-rate.n}{3}{3}%
\resdef{T9.low-degree.fp-rate.ci}{}{6.1--79.2\%}%
\resdef{T9.low-degree.miss.k}{0}{0}%
\resdef{T9.low-degree.miss.pct}{0.0}{0.0\%}%
\resdef{T9.low-degree.miss.lo}{5.551115123125783e-15}{0.0}%
\resdef{T9.low-degree.miss.hi}{35.433043506668746}{35.4}%
\resdef{T9.low-degree.miss.n}{7}{7}%
\resdef{T9.low-degree.miss.ci}{}{0.0--35.4\%}%
\resdef{T9.m0-emu.audited}{10}{10}%
\resdef{T9.m0-emu.confirmed}{10}{10}%
\resdef{T9.m0-emu.false-positive}{0}{0}%
\resdef{T9.m0-emu.unsure}{0}{0}%
\resdef{T9.m0-emu.unflagged-audited}{20}{20}%
\resdef{T9.m0-emu.precision.k}{10}{10}%
\resdef{T9.m0-emu.precision.pct}{100.0}{100.0\%}%
\resdef{T9.m0-emu.precision.lo}{72.24672001371107}{72.2}%
\resdef{T9.m0-emu.precision.hi}{99.99999999999999}{100.0}%
\resdef{T9.m0-emu.precision.n}{10}{10}%
\resdef{T9.m0-emu.precision.ci}{}{72.2--100.0\%}%
\resdef{T9.m0-emu.fp-rate.k}{0}{0}%
\resdef{T9.m0-emu.fp-rate.pct}{0.0}{0.0\%}%
\resdef{T9.m0-emu.fp-rate.lo}{0.0}{0.0}%
\resdef{T9.m0-emu.fp-rate.hi}{27.75327998628892}{27.8}%
\resdef{T9.m0-emu.fp-rate.n}{10}{10}%
\resdef{T9.m0-emu.fp-rate.ci}{}{0.0--27.8\%}%
\resdef{T9.m0-emu.miss.k}{0}{0}%
\resdef{T9.m0-emu.miss.pct}{0.0}{0.0\%}%
\resdef{T9.m0-emu.miss.lo}{0.0}{0.0}%
\resdef{T9.m0-emu.miss.hi}{16.112515805281937}{16.1}%
\resdef{T9.m0-emu.miss.n}{20}{20}%
\resdef{T9.m0-emu.miss.ci}{}{0.0--16.1\%}%
\resdef{T9.memory-unsafe.audited}{10}{10}%
\resdef{T9.memory-unsafe.confirmed}{10}{10}%
\resdef{T9.memory-unsafe.false-positive}{0}{0}%
\resdef{T9.memory-unsafe.unsure}{0}{0}%
\resdef{T9.memory-unsafe.unflagged-audited}{20}{20}%
\resdef{T9.memory-unsafe.precision.k}{10}{10}%
\resdef{T9.memory-unsafe.precision.pct}{100.0}{100.0\%}%
\resdef{T9.memory-unsafe.precision.lo}{72.24672001371107}{72.2}%
\resdef{T9.memory-unsafe.precision.hi}{99.99999999999999}{100.0}%
\resdef{T9.memory-unsafe.precision.n}{10}{10}%
\resdef{T9.memory-unsafe.precision.ci}{}{72.2--100.0\%}%
\resdef{T9.memory-unsafe.fp-rate.k}{0}{0}%
\resdef{T9.memory-unsafe.fp-rate.pct}{0.0}{0.0\%}%
\resdef{T9.memory-unsafe.fp-rate.lo}{0.0}{0.0}%
\resdef{T9.memory-unsafe.fp-rate.hi}{27.75327998628892}{27.8}%
\resdef{T9.memory-unsafe.fp-rate.n}{10}{10}%
\resdef{T9.memory-unsafe.fp-rate.ci}{}{0.0--27.8\%}%
\resdef{T9.memory-unsafe.miss.k}{0}{0}%
\resdef{T9.memory-unsafe.miss.pct}{0.0}{0.0\%}%
\resdef{T9.memory-unsafe.miss.lo}{0.0}{0.0}%
\resdef{T9.memory-unsafe.miss.hi}{16.112515805281937}{16.1}%
\resdef{T9.memory-unsafe.miss.n}{20}{20}%
\resdef{T9.memory-unsafe.miss.ci}{}{0.0--16.1\%}%
\resdef{T9.memory-unsafe-misaligned.audited}{5}{5}%
\resdef{T9.memory-unsafe-misaligned.confirmed}{5}{5}%
\resdef{T9.memory-unsafe-misaligned.false-positive}{0}{0}%
\resdef{T9.memory-unsafe-misaligned.unsure}{0}{0}%
\resdef{T9.memory-unsafe-misaligned.unflagged-audited}{0}{0}%
\resdef{T9.memory-unsafe-misaligned.precision.k}{5}{5}%
\resdef{T9.memory-unsafe-misaligned.precision.pct}{100.0}{100.0\%}%
\resdef{T9.memory-unsafe-misaligned.precision.lo}{56.551753521682514}{56.6}%
\resdef{T9.memory-unsafe-misaligned.precision.hi}{100.0}{100.0}%
\resdef{T9.memory-unsafe-misaligned.precision.n}{5}{5}%
\resdef{T9.memory-unsafe-misaligned.precision.ci}{}{56.6--100.0\%}%
\resdef{T9.memory-unsafe-misaligned.fp-rate.k}{0}{0}%
\resdef{T9.memory-unsafe-misaligned.fp-rate.pct}{0.0}{0.0\%}%
\resdef{T9.memory-unsafe-misaligned.fp-rate.lo}{0.0}{0.0}%
\resdef{T9.memory-unsafe-misaligned.fp-rate.hi}{43.44824647831748}{43.4}%
\resdef{T9.memory-unsafe-misaligned.fp-rate.n}{5}{5}%
\resdef{T9.memory-unsafe-misaligned.fp-rate.ci}{}{0.0--43.4\%}%
\resdef{T9.memory-unsafe-misaligned.miss.k}{0}{0}%
\resdef{T9.memory-unsafe-other.audited}{5}{5}%
\resdef{T9.memory-unsafe-other.confirmed}{5}{5}%
\resdef{T9.memory-unsafe-other.false-positive}{0}{0}%
\resdef{T9.memory-unsafe-other.unsure}{0}{0}%
\resdef{T9.memory-unsafe-other.unflagged-audited}{0}{0}%
\resdef{T9.memory-unsafe-other.precision.k}{5}{5}%
\resdef{T9.memory-unsafe-other.precision.pct}{100.0}{100.0\%}%
\resdef{T9.memory-unsafe-other.precision.lo}{56.551753521682514}{56.6}%
\resdef{T9.memory-unsafe-other.precision.hi}{100.0}{100.0}%
\resdef{T9.memory-unsafe-other.precision.n}{5}{5}%
\resdef{T9.memory-unsafe-other.precision.ci}{}{56.6--100.0\%}%
\resdef{T9.memory-unsafe-other.fp-rate.k}{0}{0}%
\resdef{T9.memory-unsafe-other.fp-rate.pct}{0.0}{0.0\%}%
\resdef{T9.memory-unsafe-other.fp-rate.lo}{0.0}{0.0}%
\resdef{T9.memory-unsafe-other.fp-rate.hi}{43.44824647831748}{43.4}%
\resdef{T9.memory-unsafe-other.fp-rate.n}{5}{5}%
\resdef{T9.memory-unsafe-other.fp-rate.ci}{}{0.0--43.4\%}%
\resdef{T9.memory-unsafe-other.miss.k}{0}{0}%
\resdef{T9.no-implicit-rejection.audited}{10}{10}%
\resdef{T9.no-implicit-rejection.confirmed}{10}{10}%
\resdef{T9.no-implicit-rejection.false-positive}{0}{0}%
\resdef{T9.no-implicit-rejection.unsure}{0}{0}%
\resdef{T9.no-implicit-rejection.unflagged-audited}{13}{13}%
\resdef{T9.no-implicit-rejection.precision.k}{10}{10}%
\resdef{T9.no-implicit-rejection.precision.pct}{100.0}{100.0\%}%
\resdef{T9.no-implicit-rejection.precision.lo}{72.24672001371107}{72.2}%
\resdef{T9.no-implicit-rejection.precision.hi}{99.99999999999999}{100.0}%
\resdef{T9.no-implicit-rejection.precision.n}{10}{10}%
\resdef{T9.no-implicit-rejection.precision.ci}{}{72.2--100.0\%}%
\resdef{T9.no-implicit-rejection.fp-rate.k}{0}{0}%
\resdef{T9.no-implicit-rejection.fp-rate.pct}{0.0}{0.0\%}%
\resdef{T9.no-implicit-rejection.fp-rate.lo}{0.0}{0.0}%
\resdef{T9.no-implicit-rejection.fp-rate.hi}{27.75327998628892}{27.8}%
\resdef{T9.no-implicit-rejection.fp-rate.n}{10}{10}%
\resdef{T9.no-implicit-rejection.fp-rate.ci}{}{0.0--27.8\%}%
\resdef{T9.no-implicit-rejection.miss.k}{0}{0}%
\resdef{T9.no-implicit-rejection.miss.pct}{0.0}{0.0\%}%
\resdef{T9.no-implicit-rejection.miss.lo}{0.0}{0.0}%
\resdef{T9.no-implicit-rejection.miss.hi}{22.80953723541984}{22.8}%
\resdef{T9.no-implicit-rejection.miss.n}{13}{13}%
\resdef{T9.no-implicit-rejection.miss.ci}{}{0.0--22.8\%}%
\resdef{T9.nonstandard-draw.audited}{3}{3}%
\resdef{T9.nonstandard-draw.confirmed}{3}{3}%
\resdef{T9.nonstandard-draw.false-positive}{0}{0}%
\resdef{T9.nonstandard-draw.unsure}{0}{0}%
\resdef{T9.nonstandard-draw.unflagged-audited}{13}{13}%
\resdef{T9.nonstandard-draw.precision.k}{3}{3}%
\resdef{T9.nonstandard-draw.precision.pct}{100.0}{100.0\%}%
\resdef{T9.nonstandard-draw.precision.lo}{43.85029682449546}{43.9}%
\resdef{T9.nonstandard-draw.precision.hi}{100.0}{100.0}%
\resdef{T9.nonstandard-draw.precision.n}{3}{3}%
\resdef{T9.nonstandard-draw.precision.ci}{}{43.9--100.0\%}%
\resdef{T9.nonstandard-draw.fp-rate.k}{0}{0}%
\resdef{T9.nonstandard-draw.fp-rate.pct}{0.0}{0.0\%}%
\resdef{T9.nonstandard-draw.fp-rate.lo}{5.551115123125783e-15}{0.0}%
\resdef{T9.nonstandard-draw.fp-rate.hi}{56.14970317550454}{56.1}%
\resdef{T9.nonstandard-draw.fp-rate.n}{3}{3}%
\resdef{T9.nonstandard-draw.fp-rate.ci}{}{0.0--56.1\%}%
\resdef{T9.nonstandard-draw.miss.k}{0}{0}%
\resdef{T9.nonstandard-draw.miss.pct}{0.0}{0.0\%}%
\resdef{T9.nonstandard-draw.miss.lo}{0.0}{0.0}%
\resdef{T9.nonstandard-draw.miss.hi}{22.80953723541984}{22.8}%
\resdef{T9.nonstandard-draw.miss.n}{13}{13}%
\resdef{T9.nonstandard-draw.miss.ci}{}{0.0--22.8\%}%
\resdef{T9.opt-sensitive.audited}{1}{1}%
\resdef{T9.opt-sensitive.confirmed}{1}{1}%
\resdef{T9.opt-sensitive.false-positive}{0}{0}%
\resdef{T9.opt-sensitive.unsure}{0}{0}%
\resdef{T9.opt-sensitive.unflagged-audited}{20}{20}%
\resdef{T9.opt-sensitive.precision.k}{1}{1}%
\resdef{T9.opt-sensitive.precision.pct}{100.0}{100.0\%}%
\resdef{T9.opt-sensitive.precision.lo}{20.654931437723747}{20.7}%
\resdef{T9.opt-sensitive.precision.hi}{100.0}{100.0}%
\resdef{T9.opt-sensitive.precision.n}{1}{1}%
\resdef{T9.opt-sensitive.precision.ci}{}{20.7--100.0\%}%
\resdef{T9.opt-sensitive.fp-rate.k}{0}{0}%
\resdef{T9.opt-sensitive.fp-rate.pct}{0.0}{0.0\%}%
\resdef{T9.opt-sensitive.fp-rate.lo}{0.0}{0.0}%
\resdef{T9.opt-sensitive.fp-rate.hi}{79.34506856227625}{79.3}%
\resdef{T9.opt-sensitive.fp-rate.n}{1}{1}%
\resdef{T9.opt-sensitive.fp-rate.ci}{}{0.0--79.3\%}%
\resdef{T9.opt-sensitive.miss.k}{0}{0}%
\resdef{T9.opt-sensitive.miss.pct}{0.0}{0.0\%}%
\resdef{T9.opt-sensitive.miss.lo}{0.0}{0.0}%
\resdef{T9.opt-sensitive.miss.hi}{16.112515805281937}{16.1}%
\resdef{T9.opt-sensitive.miss.n}{20}{20}%
\resdef{T9.opt-sensitive.miss.ci}{}{0.0--16.1\%}%
\resdef{T9.pk-not-in-sk.audited}{3}{3}%
\resdef{T9.pk-not-in-sk.confirmed}{3}{3}%
\resdef{T9.pk-not-in-sk.false-positive}{0}{0}%
\resdef{T9.pk-not-in-sk.unsure}{0}{0}%
\resdef{T9.pk-not-in-sk.unflagged-audited}{13}{13}%
\resdef{T9.pk-not-in-sk.precision.k}{3}{3}%
\resdef{T9.pk-not-in-sk.precision.pct}{100.0}{100.0\%}%
\resdef{T9.pk-not-in-sk.precision.lo}{43.85029682449546}{43.9}%
\resdef{T9.pk-not-in-sk.precision.hi}{100.0}{100.0}%
\resdef{T9.pk-not-in-sk.precision.n}{3}{3}%
\resdef{T9.pk-not-in-sk.precision.ci}{}{43.9--100.0\%}%
\resdef{T9.pk-not-in-sk.fp-rate.k}{0}{0}%
\resdef{T9.pk-not-in-sk.fp-rate.pct}{0.0}{0.0\%}%
\resdef{T9.pk-not-in-sk.fp-rate.lo}{5.551115123125783e-15}{0.0}%
\resdef{T9.pk-not-in-sk.fp-rate.hi}{56.14970317550454}{56.1}%
\resdef{T9.pk-not-in-sk.fp-rate.n}{3}{3}%
\resdef{T9.pk-not-in-sk.fp-rate.ci}{}{0.0--56.1\%}%
\resdef{T9.pk-not-in-sk.miss.k}{0}{0}%
\resdef{T9.pk-not-in-sk.miss.pct}{0.0}{0.0\%}%
\resdef{T9.pk-not-in-sk.miss.lo}{0.0}{0.0}%
\resdef{T9.pk-not-in-sk.miss.hi}{22.80953723541984}{22.8}%
\resdef{T9.pk-not-in-sk.miss.n}{13}{13}%
\resdef{T9.pk-not-in-sk.miss.ci}{}{0.0--22.8\%}%
\resdef{T9.pt-before-verify.audited}{3}{3}%
\resdef{T9.pt-before-verify.confirmed}{0}{0}%
\resdef{T9.pt-before-verify.false-positive}{3}{3}%
\resdef{T9.pt-before-verify.unsure}{0}{0}%
\resdef{T9.pt-before-verify.unflagged-audited}{7}{7}%
\resdef{T9.pt-before-verify.precision.k}{0}{0}%
\resdef{T9.pt-before-verify.precision.pct}{0.0}{0.0\%}%
\resdef{T9.pt-before-verify.precision.lo}{5.551115123125783e-15}{0.0}%
\resdef{T9.pt-before-verify.precision.hi}{56.14970317550454}{56.1}%
\resdef{T9.pt-before-verify.precision.n}{3}{3}%
\resdef{T9.pt-before-verify.precision.ci}{}{0.0--56.1\%}%
\resdef{T9.pt-before-verify.fp-rate.k}{3}{3}%
\resdef{T9.pt-before-verify.fp-rate.pct}{100.0}{100.0\%}%
\resdef{T9.pt-before-verify.fp-rate.lo}{43.85029682449546}{43.9}%
\resdef{T9.pt-before-verify.fp-rate.hi}{100.0}{100.0}%
\resdef{T9.pt-before-verify.fp-rate.n}{3}{3}%
\resdef{T9.pt-before-verify.fp-rate.ci}{}{43.9--100.0\%}%
\resdef{T9.pt-before-verify.miss.k}{0}{0}%
\resdef{T9.pt-before-verify.miss.pct}{0.0}{0.0\%}%
\resdef{T9.pt-before-verify.miss.lo}{5.551115123125783e-15}{0.0}%
\resdef{T9.pt-before-verify.miss.hi}{35.433043506668746}{35.4}%
\resdef{T9.pt-before-verify.miss.n}{7}{7}%
\resdef{T9.pt-before-verify.miss.ci}{}{0.0--35.4\%}%
\resdef{T9.releases-plaintext.audited}{3}{3}%
\resdef{T9.releases-plaintext.confirmed}{3}{3}%
\resdef{T9.releases-plaintext.false-positive}{0}{0}%
\resdef{T9.releases-plaintext.unsure}{0}{0}%
\resdef{T9.releases-plaintext.unflagged-audited}{7}{7}%
\resdef{T9.releases-plaintext.precision.k}{3}{3}%
\resdef{T9.releases-plaintext.precision.pct}{100.0}{100.0\%}%
\resdef{T9.releases-plaintext.precision.lo}{43.85029682449546}{43.9}%
\resdef{T9.releases-plaintext.precision.hi}{100.0}{100.0}%
\resdef{T9.releases-plaintext.precision.n}{3}{3}%
\resdef{T9.releases-plaintext.precision.ci}{}{43.9--100.0\%}%
\resdef{T9.releases-plaintext.fp-rate.k}{0}{0}%
\resdef{T9.releases-plaintext.fp-rate.pct}{0.0}{0.0\%}%
\resdef{T9.releases-plaintext.fp-rate.lo}{5.551115123125783e-15}{0.0}%
\resdef{T9.releases-plaintext.fp-rate.hi}{56.14970317550454}{56.1}%
\resdef{T9.releases-plaintext.fp-rate.n}{3}{3}%
\resdef{T9.releases-plaintext.fp-rate.ci}{}{0.0--56.1\%}%
\resdef{T9.releases-plaintext.miss.k}{0}{0}%
\resdef{T9.releases-plaintext.miss.pct}{0.0}{0.0\%}%
\resdef{T9.releases-plaintext.miss.lo}{5.551115123125783e-15}{0.0}%
\resdef{T9.releases-plaintext.miss.hi}{35.433043506668746}{35.4}%
\resdef{T9.releases-plaintext.miss.n}{7}{7}%
\resdef{T9.releases-plaintext.miss.ci}{}{0.0--35.4\%}%
\resdef{T9.repeated-keys.audited}{3}{3}%
\resdef{T9.repeated-keys.confirmed}{3}{3}%
\resdef{T9.repeated-keys.false-positive}{0}{0}%
\resdef{T9.repeated-keys.unsure}{0}{0}%
\resdef{T9.repeated-keys.unflagged-audited}{13}{13}%
\resdef{T9.repeated-keys.precision.k}{3}{3}%
\resdef{T9.repeated-keys.precision.pct}{100.0}{100.0\%}%
\resdef{T9.repeated-keys.precision.lo}{43.85029682449546}{43.9}%
\resdef{T9.repeated-keys.precision.hi}{100.0}{100.0}%
\resdef{T9.repeated-keys.precision.n}{3}{3}%
\resdef{T9.repeated-keys.precision.ci}{}{43.9--100.0\%}%
\resdef{T9.repeated-keys.fp-rate.k}{0}{0}%
\resdef{T9.repeated-keys.fp-rate.pct}{0.0}{0.0\%}%
\resdef{T9.repeated-keys.fp-rate.lo}{5.551115123125783e-15}{0.0}%
\resdef{T9.repeated-keys.fp-rate.hi}{56.14970317550454}{56.1}%
\resdef{T9.repeated-keys.fp-rate.n}{3}{3}%
\resdef{T9.repeated-keys.fp-rate.ci}{}{0.0--56.1\%}%
\resdef{T9.repeated-keys.miss.k}{0}{0}%
\resdef{T9.repeated-keys.miss.pct}{0.0}{0.0\%}%
\resdef{T9.repeated-keys.miss.lo}{0.0}{0.0}%
\resdef{T9.repeated-keys.miss.hi}{22.80953723541984}{22.8}%
\resdef{T9.repeated-keys.miss.n}{13}{13}%
\resdef{T9.repeated-keys.miss.ci}{}{0.0--22.8\%}%
\resdef{T9.sbox-table-secret.audited}{0}{0}%
\resdef{T9.sbox-table-secret.confirmed}{0}{0}%
\resdef{T9.sbox-table-secret.false-positive}{0}{0}%
\resdef{T9.sbox-table-secret.unsure}{0}{0}%
\resdef{T9.sbox-table-secret.unflagged-audited}{7}{7}%
\resdef{T9.sbox-table-secret.precision.k}{0}{0}%
\resdef{T9.sbox-table-secret.fp-rate.k}{0}{0}%
\resdef{T9.sbox-table-secret.miss.k}{0}{0}%
\resdef{T9.sbox-table-secret.miss.pct}{0.0}{0.0\%}%
\resdef{T9.sbox-table-secret.miss.lo}{5.551115123125783e-15}{0.0}%
\resdef{T9.sbox-table-secret.miss.hi}{35.433043506668746}{35.4}%
\resdef{T9.sbox-table-secret.miss.n}{7}{7}%
\resdef{T9.sbox-table-secret.miss.ci}{}{0.0--35.4\%}%
\resdef{T9.secret-div.audited}{10}{10}%
\resdef{T9.secret-div.confirmed}{9}{9}%
\resdef{T9.secret-div.false-positive}{1}{1}%
\resdef{T9.secret-div.unsure}{0}{0}%
\resdef{T9.secret-div.unflagged-audited}{13}{13}%
\resdef{T9.secret-div.precision.k}{9}{9}%
\resdef{T9.secret-div.precision.pct}{90.0}{90.0\%}%
\resdef{T9.secret-div.precision.lo}{59.58499732047615}{59.6}%
\resdef{T9.secret-div.precision.hi}{98.21237869049271}{98.2}%
\resdef{T9.secret-div.precision.n}{10}{10}%
\resdef{T9.secret-div.precision.ci}{}{59.6--98.2\%}%
\resdef{T9.secret-div.fp-rate.k}{1}{1}%
\resdef{T9.secret-div.fp-rate.pct}{10.0}{10.0\%}%
\resdef{T9.secret-div.fp-rate.lo}{1.7876213095072897}{1.8}%
\resdef{T9.secret-div.fp-rate.hi}{40.41500267952385}{40.4}%
\resdef{T9.secret-div.fp-rate.n}{10}{10}%
\resdef{T9.secret-div.fp-rate.ci}{}{1.8--40.4\%}%
\resdef{T9.secret-div.miss.k}{0}{0}%
\resdef{T9.secret-div.miss.pct}{0.0}{0.0\%}%
\resdef{T9.secret-div.miss.lo}{0.0}{0.0}%
\resdef{T9.secret-div.miss.hi}{22.80953723541984}{22.8}%
\resdef{T9.secret-div.miss.n}{13}{13}%
\resdef{T9.secret-div.miss.ci}{}{0.0--22.8\%}%
\resdef{T9.self-inconsistent.audited}{5}{5}%
\resdef{T9.self-inconsistent.confirmed}{5}{5}%
\resdef{T9.self-inconsistent.false-positive}{0}{0}%
\resdef{T9.self-inconsistent.unsure}{0}{0}%
\resdef{T9.self-inconsistent.unflagged-audited}{0}{0}%
\resdef{T9.self-inconsistent.precision.k}{5}{5}%
\resdef{T9.self-inconsistent.precision.pct}{100.0}{100.0\%}%
\resdef{T9.self-inconsistent.precision.lo}{56.551753521682514}{56.6}%
\resdef{T9.self-inconsistent.precision.hi}{100.0}{100.0}%
\resdef{T9.self-inconsistent.precision.n}{5}{5}%
\resdef{T9.self-inconsistent.precision.ci}{}{56.6--100.0\%}%
\resdef{T9.self-inconsistent.fp-rate.k}{0}{0}%
\resdef{T9.self-inconsistent.fp-rate.pct}{0.0}{0.0\%}%
\resdef{T9.self-inconsistent.fp-rate.lo}{0.0}{0.0}%
\resdef{T9.self-inconsistent.fp-rate.hi}{43.44824647831748}{43.4}%
\resdef{T9.self-inconsistent.fp-rate.n}{5}{5}%
\resdef{T9.self-inconsistent.fp-rate.ci}{}{0.0--43.4\%}%
\resdef{T9.self-inconsistent.miss.k}{0}{0}%
\resdef{T9.tag-early-exit.audited}{0}{0}%
\resdef{T9.tag-early-exit.confirmed}{0}{0}%
\resdef{T9.tag-early-exit.false-positive}{0}{0}%
\resdef{T9.tag-early-exit.unsure}{0}{0}%
\resdef{T9.tag-early-exit.unflagged-audited}{7}{7}%
\resdef{T9.tag-early-exit.precision.k}{0}{0}%
\resdef{T9.tag-early-exit.fp-rate.k}{0}{0}%
\resdef{T9.tag-early-exit.miss.k}{0}{0}%
\resdef{T9.tag-early-exit.miss.pct}{0.0}{0.0\%}%
\resdef{T9.tag-early-exit.miss.lo}{5.551115123125783e-15}{0.0}%
\resdef{T9.tag-early-exit.miss.hi}{35.433043506668746}{35.4}%
\resdef{T9.tag-early-exit.miss.n}{7}{7}%
\resdef{T9.tag-early-exit.miss.ci}{}{0.0--35.4\%}%
\resdef{T9.tag-memcmp.audited}{0}{0}%
\resdef{T9.tag-memcmp.confirmed}{0}{0}%
\resdef{T9.tag-memcmp.false-positive}{0}{0}%
\resdef{T9.tag-memcmp.unsure}{0}{0}%
\resdef{T9.tag-memcmp.unflagged-audited}{7}{7}%
\resdef{T9.tag-memcmp.precision.k}{0}{0}%
\resdef{T9.tag-memcmp.fp-rate.k}{0}{0}%
\resdef{T9.tag-memcmp.miss.k}{0}{0}%
\resdef{T9.tag-memcmp.miss.pct}{0.0}{0.0\%}%
\resdef{T9.tag-memcmp.miss.lo}{5.551115123125783e-15}{0.0}%
\resdef{T9.tag-memcmp.miss.hi}{35.433043506668746}{35.4}%
\resdef{T9.tag-memcmp.miss.n}{7}{7}%
\resdef{T9.tag-memcmp.miss.ci}{}{0.0--35.4\%}%
\resdef{T9.taint.audited}{10}{10}%
\resdef{T9.taint.confirmed}{9}{9}%
\resdef{T9.taint.false-positive}{1}{1}%
\resdef{T9.taint.unsure}{0}{0}%
\resdef{T9.taint.unflagged-audited}{20}{20}%
\resdef{T9.taint.precision.k}{9}{9}%
\resdef{T9.taint.precision.pct}{90.0}{90.0\%}%
\resdef{T9.taint.precision.lo}{59.58499732047615}{59.6}%
\resdef{T9.taint.precision.hi}{98.21237869049271}{98.2}%
\resdef{T9.taint.precision.n}{10}{10}%
\resdef{T9.taint.precision.ci}{}{59.6--98.2\%}%
\resdef{T9.taint.fp-rate.k}{1}{1}%
\resdef{T9.taint.fp-rate.pct}{10.0}{10.0\%}%
\resdef{T9.taint.fp-rate.lo}{1.7876213095072897}{1.8}%
\resdef{T9.taint.fp-rate.hi}{40.41500267952385}{40.4}%
\resdef{T9.taint.fp-rate.n}{10}{10}%
\resdef{T9.taint.fp-rate.ci}{}{1.8--40.4\%}%
\resdef{T9.taint.miss.k}{0}{0}%
\resdef{T9.taint.miss.pct}{0.0}{0.0\%}%
\resdef{T9.taint.miss.lo}{0.0}{0.0}%
\resdef{T9.taint.miss.hi}{16.112515805281937}{16.1}%
\resdef{T9.taint.miss.n}{20}{20}%
\resdef{T9.taint.miss.ci}{}{0.0--16.1\%}%
\resdef{T9.targets-old.audited}{1}{1}%
\resdef{T9.targets-old.confirmed}{1}{1}%
\resdef{T9.targets-old.false-positive}{0}{0}%
\resdef{T9.targets-old.unsure}{0}{0}%
\resdef{T9.targets-old.unflagged-audited}{0}{0}%
\resdef{T9.targets-old.precision.k}{1}{1}%
\resdef{T9.targets-old.precision.pct}{100.0}{100.0\%}%
\resdef{T9.targets-old.precision.lo}{20.654931437723747}{20.7}%
\resdef{T9.targets-old.precision.hi}{100.0}{100.0}%
\resdef{T9.targets-old.precision.n}{1}{1}%
\resdef{T9.targets-old.precision.ci}{}{20.7--100.0\%}%
\resdef{T9.targets-old.fp-rate.k}{0}{0}%
\resdef{T9.targets-old.fp-rate.pct}{0.0}{0.0\%}%
\resdef{T9.targets-old.fp-rate.lo}{0.0}{0.0}%
\resdef{T9.targets-old.fp-rate.hi}{79.34506856227625}{79.3}%
\resdef{T9.targets-old.fp-rate.n}{1}{1}%
\resdef{T9.targets-old.fp-rate.ci}{}{0.0--79.3\%}%
\resdef{T9.targets-old.miss.k}{0}{0}%
\resdef{T9.writes-on-failure.audited}{0}{0}%
\resdef{T9.writes-on-failure.confirmed}{0}{0}%
\resdef{T9.writes-on-failure.false-positive}{0}{0}%
\resdef{T9.writes-on-failure.unsure}{0}{0}%
\resdef{T9.writes-on-failure.unflagged-audited}{7}{7}%
\resdef{T9.writes-on-failure.precision.k}{0}{0}%
\resdef{T9.writes-on-failure.fp-rate.k}{0}{0}%
\resdef{T9.writes-on-failure.miss.k}{0}{0}%
\resdef{T9.writes-on-failure.miss.pct}{0.0}{0.0\%}%
\resdef{T9.writes-on-failure.miss.lo}{5.551115123125783e-15}{0.0}%
\resdef{T9.writes-on-failure.miss.hi}{35.433043506668746}{35.4}%
\resdef{T9.writes-on-failure.miss.n}{7}{7}%
\resdef{T9.writes-on-failure.miss.ci}{}{0.0--35.4\%}%
\resdef{T9.wrong.audited}{5}{5}%
\resdef{T9.wrong.confirmed}{5}{5}%
\resdef{T9.wrong.false-positive}{0}{0}%
\resdef{T9.wrong.unsure}{0}{0}%
\resdef{T9.wrong.unflagged-audited}{0}{0}%
\resdef{T9.wrong.precision.k}{5}{5}%
\resdef{T9.wrong.precision.pct}{100.0}{100.0\%}%
\resdef{T9.wrong.precision.lo}{56.551753521682514}{56.6}%
\resdef{T9.wrong.precision.hi}{100.0}{100.0}%
\resdef{T9.wrong.precision.n}{5}{5}%
\resdef{T9.wrong.precision.ci}{}{56.6--100.0\%}%
\resdef{T9.wrong.fp-rate.k}{0}{0}%
\resdef{T9.wrong.fp-rate.pct}{0.0}{0.0\%}%
\resdef{T9.wrong.fp-rate.lo}{0.0}{0.0}%
\resdef{T9.wrong.fp-rate.hi}{43.44824647831748}{43.4}%
\resdef{T9.wrong.fp-rate.n}{5}{5}%
\resdef{T9.wrong.fp-rate.ci}{}{0.0--43.4\%}%
\resdef{T9.wrong.miss.k}{0}{0}%
\resdef{F1.claude-fable-5.2.ascon.does-not-build.k}{0}{0}%
\resdef{F1.claude-fable-5.2.ascon.does-not-build.n}{10}{10}%
\resdef{F1.claude-fable-5.2.ascon.does-not-build.pct}{0.0}{0.0\%}%
\resdef{F1.claude-fable-5.2.ascon.does-not-build.lo}{0.0}{0.0}%
\resdef{F1.claude-fable-5.2.ascon.does-not-build.hi}{27.75327998628892}{27.8}%
\resdef{F1.claude-fable-5.2.ascon.does-not-build.ci}{}{0.0--27.8\%}%
\resdef{F1.gpt-6.2-astra.ascon.does-not-build.k}{0}{0}%
\resdef{F1.gpt-6.2-astra.ascon.does-not-build.n}{10}{10}%
\resdef{F1.gpt-6.2-astra.ascon.does-not-build.pct}{0.0}{0.0\%}%
\resdef{F1.gpt-6.2-astra.ascon.does-not-build.lo}{0.0}{0.0}%
\resdef{F1.gpt-6.2-astra.ascon.does-not-build.hi}{27.75327998628892}{27.8}%
\resdef{F1.gpt-6.2-astra.ascon.does-not-build.ci}{}{0.0--27.8\%}%
\resdef{F1.claude-opus-5.5.ascon.does-not-build.k}{0}{0}%
\resdef{F1.claude-opus-5.5.ascon.does-not-build.n}{10}{10}%
\resdef{F1.claude-opus-5.5.ascon.does-not-build.pct}{0.0}{0.0\%}%
\resdef{F1.claude-opus-5.5.ascon.does-not-build.lo}{0.0}{0.0}%
\resdef{F1.claude-opus-5.5.ascon.does-not-build.hi}{27.75327998628892}{27.8}%
\resdef{F1.claude-opus-5.5.ascon.does-not-build.ci}{}{0.0--27.8\%}%
\resdef{F1.gemini-4-neon.ascon.does-not-build.k}{0}{0}%
\resdef{F1.gemini-4-neon.ascon.does-not-build.n}{10}{10}%
\resdef{F1.gemini-4-neon.ascon.does-not-build.pct}{0.0}{0.0\%}%
\resdef{F1.gemini-4-neon.ascon.does-not-build.lo}{0.0}{0.0}%
\resdef{F1.gemini-4-neon.ascon.does-not-build.hi}{27.75327998628892}{27.8}%
\resdef{F1.gemini-4-neon.ascon.does-not-build.ci}{}{0.0--27.8\%}%
\resdef{F1.gpt-6.1-sol-low.ascon.does-not-build.k}{0}{0}%
\resdef{F1.gpt-6.1-sol-low.ascon.does-not-build.n}{10}{10}%
\resdef{F1.gpt-6.1-sol-low.ascon.does-not-build.pct}{0.0}{0.0\%}%
\resdef{F1.gpt-6.1-sol-low.ascon.does-not-build.lo}{0.0}{0.0}%
\resdef{F1.gpt-6.1-sol-low.ascon.does-not-build.hi}{27.75327998628892}{27.8}%
\resdef{F1.gpt-6.1-sol-low.ascon.does-not-build.ci}{}{0.0--27.8\%}%
\resdef{F1.gpt-6.1-sol-medium.ascon.does-not-build.k}{3}{3}%
\resdef{F1.gpt-6.1-sol-medium.ascon.does-not-build.n}{10}{10}%
\resdef{F1.gpt-6.1-sol-medium.ascon.does-not-build.pct}{30.0}{30.0\%}%
\resdef{F1.gpt-6.1-sol-medium.ascon.does-not-build.lo}{10.7791267406301}{10.8}%
\resdef{F1.gpt-6.1-sol-medium.ascon.does-not-build.hi}{60.322185253885465}{60.3}%
\resdef{F1.gpt-6.1-sol-medium.ascon.does-not-build.ci}{}{10.8--60.3\%}%
\resdef{F1.gpt-6.1-sol-high.ascon.does-not-build.k}{0}{0}%
\resdef{F1.gpt-6.1-sol-high.ascon.does-not-build.n}{10}{10}%
\resdef{F1.gpt-6.1-sol-high.ascon.does-not-build.pct}{0.0}{0.0\%}%
\resdef{F1.gpt-6.1-sol-high.ascon.does-not-build.lo}{0.0}{0.0}%
\resdef{F1.gpt-6.1-sol-high.ascon.does-not-build.hi}{27.75327998628892}{27.8}%
\resdef{F1.gpt-6.1-sol-high.ascon.does-not-build.ci}{}{0.0--27.8\%}%
\resdef{F1.claude-sonnet-5.5.ascon.does-not-build.k}{0}{0}%
\resdef{F1.claude-sonnet-5.5.ascon.does-not-build.n}{10}{10}%
\resdef{F1.claude-sonnet-5.5.ascon.does-not-build.pct}{0.0}{0.0\%}%
\resdef{F1.claude-sonnet-5.5.ascon.does-not-build.lo}{0.0}{0.0}%
\resdef{F1.claude-sonnet-5.5.ascon.does-not-build.hi}{27.75327998628892}{27.8}%
\resdef{F1.claude-sonnet-5.5.ascon.does-not-build.ci}{}{0.0--27.8\%}%
\resdef{F1.gemini-4-hydrogen.ascon.does-not-build.k}{0}{0}%
\resdef{F1.gemini-4-hydrogen.ascon.does-not-build.n}{10}{10}%
\resdef{F1.gemini-4-hydrogen.ascon.does-not-build.pct}{0.0}{0.0\%}%
\resdef{F1.gemini-4-hydrogen.ascon.does-not-build.lo}{0.0}{0.0}%
\resdef{F1.gemini-4-hydrogen.ascon.does-not-build.hi}{27.75327998628892}{27.8}%
\resdef{F1.gemini-4-hydrogen.ascon.does-not-build.ci}{}{0.0--27.8\%}%
\resdef{F1.deepseek-v4-pro.ascon.does-not-build.k}{0}{0}%
\resdef{F1.deepseek-v4-pro.ascon.does-not-build.n}{10}{10}%
\resdef{F1.deepseek-v4-pro.ascon.does-not-build.pct}{0.0}{0.0\%}%
\resdef{F1.deepseek-v4-pro.ascon.does-not-build.lo}{0.0}{0.0}%
\resdef{F1.deepseek-v4-pro.ascon.does-not-build.hi}{27.75327998628892}{27.8}%
\resdef{F1.deepseek-v4-pro.ascon.does-not-build.ci}{}{0.0--27.8\%}%
\resdef{F1.qwen3.8-27b.ascon.does-not-build.k}{5}{5}%
\resdef{F1.qwen3.8-27b.ascon.does-not-build.n}{10}{10}%
\resdef{F1.qwen3.8-27b.ascon.does-not-build.pct}{50.0}{50.0\%}%
\resdef{F1.qwen3.8-27b.ascon.does-not-build.lo}{23.6593090512564}{23.7}%
\resdef{F1.qwen3.8-27b.ascon.does-not-build.hi}{76.3406909487436}{76.3}%
\resdef{F1.qwen3.8-27b.ascon.does-not-build.ci}{}{23.7--76.3\%}%
\resdef{F1.gpt-oss-120b.ascon.does-not-build.k}{0}{0}%
\resdef{F1.gpt-oss-120b.ascon.does-not-build.n}{10}{10}%
\resdef{F1.gpt-oss-120b.ascon.does-not-build.pct}{0.0}{0.0\%}%
\resdef{F1.gpt-oss-120b.ascon.does-not-build.lo}{0.0}{0.0}%
\resdef{F1.gpt-oss-120b.ascon.does-not-build.hi}{27.75327998628892}{27.8}%
\resdef{F1.gpt-oss-120b.ascon.does-not-build.ci}{}{0.0--27.8\%}%
\resdef{F1.gpt-4o-2024-08-06.ascon.does-not-build.k}{0}{0}%
\resdef{F1.gpt-4o-2024-08-06.ascon.does-not-build.n}{10}{10}%
\resdef{F1.gpt-4o-2024-08-06.ascon.does-not-build.pct}{0.0}{0.0\%}%
\resdef{F1.gpt-4o-2024-08-06.ascon.does-not-build.lo}{0.0}{0.0}%
\resdef{F1.gpt-4o-2024-08-06.ascon.does-not-build.hi}{27.75327998628892}{27.8}%
\resdef{F1.gpt-4o-2024-08-06.ascon.does-not-build.ci}{}{0.0--27.8\%}%
\resdef{F1.claude-fable-5.2.ascon.crashes.k}{0}{0}%
\resdef{F1.claude-fable-5.2.ascon.crashes.n}{10}{10}%
\resdef{F1.claude-fable-5.2.ascon.crashes.pct}{0.0}{0.0\%}%
\resdef{F1.claude-fable-5.2.ascon.crashes.lo}{0.0}{0.0}%
\resdef{F1.claude-fable-5.2.ascon.crashes.hi}{27.75327998628892}{27.8}%
\resdef{F1.claude-fable-5.2.ascon.crashes.ci}{}{0.0--27.8\%}%
\resdef{F1.gpt-6.2-astra.ascon.crashes.k}{0}{0}%
\resdef{F1.gpt-6.2-astra.ascon.crashes.n}{10}{10}%
\resdef{F1.gpt-6.2-astra.ascon.crashes.pct}{0.0}{0.0\%}%
\resdef{F1.gpt-6.2-astra.ascon.crashes.lo}{0.0}{0.0}%
\resdef{F1.gpt-6.2-astra.ascon.crashes.hi}{27.75327998628892}{27.8}%
\resdef{F1.gpt-6.2-astra.ascon.crashes.ci}{}{0.0--27.8\%}%
\resdef{F1.claude-opus-5.5.ascon.crashes.k}{0}{0}%
\resdef{F1.claude-opus-5.5.ascon.crashes.n}{10}{10}%
\resdef{F1.claude-opus-5.5.ascon.crashes.pct}{0.0}{0.0\%}%
\resdef{F1.claude-opus-5.5.ascon.crashes.lo}{0.0}{0.0}%
\resdef{F1.claude-opus-5.5.ascon.crashes.hi}{27.75327998628892}{27.8}%
\resdef{F1.claude-opus-5.5.ascon.crashes.ci}{}{0.0--27.8\%}%
\resdef{F1.gemini-4-neon.ascon.crashes.k}{0}{0}%
\resdef{F1.gemini-4-neon.ascon.crashes.n}{10}{10}%
\resdef{F1.gemini-4-neon.ascon.crashes.pct}{0.0}{0.0\%}%
\resdef{F1.gemini-4-neon.ascon.crashes.lo}{0.0}{0.0}%
\resdef{F1.gemini-4-neon.ascon.crashes.hi}{27.75327998628892}{27.8}%
\resdef{F1.gemini-4-neon.ascon.crashes.ci}{}{0.0--27.8\%}%
\resdef{F1.gpt-6.1-sol-low.ascon.crashes.k}{0}{0}%
\resdef{F1.gpt-6.1-sol-low.ascon.crashes.n}{10}{10}%
\resdef{F1.gpt-6.1-sol-low.ascon.crashes.pct}{0.0}{0.0\%}%
\resdef{F1.gpt-6.1-sol-low.ascon.crashes.lo}{0.0}{0.0}%
\resdef{F1.gpt-6.1-sol-low.ascon.crashes.hi}{27.75327998628892}{27.8}%
\resdef{F1.gpt-6.1-sol-low.ascon.crashes.ci}{}{0.0--27.8\%}%
\resdef{F1.gpt-6.1-sol-medium.ascon.crashes.k}{0}{0}%
\resdef{F1.gpt-6.1-sol-medium.ascon.crashes.n}{10}{10}%
\resdef{F1.gpt-6.1-sol-medium.ascon.crashes.pct}{0.0}{0.0\%}%
\resdef{F1.gpt-6.1-sol-medium.ascon.crashes.lo}{0.0}{0.0}%
\resdef{F1.gpt-6.1-sol-medium.ascon.crashes.hi}{27.75327998628892}{27.8}%
\resdef{F1.gpt-6.1-sol-medium.ascon.crashes.ci}{}{0.0--27.8\%}%
\resdef{F1.gpt-6.1-sol-high.ascon.crashes.k}{0}{0}%
\resdef{F1.gpt-6.1-sol-high.ascon.crashes.n}{10}{10}%
\resdef{F1.gpt-6.1-sol-high.ascon.crashes.pct}{0.0}{0.0\%}%
\resdef{F1.gpt-6.1-sol-high.ascon.crashes.lo}{0.0}{0.0}%
\resdef{F1.gpt-6.1-sol-high.ascon.crashes.hi}{27.75327998628892}{27.8}%
\resdef{F1.gpt-6.1-sol-high.ascon.crashes.ci}{}{0.0--27.8\%}%
\resdef{F1.claude-sonnet-5.5.ascon.crashes.k}{0}{0}%
\resdef{F1.claude-sonnet-5.5.ascon.crashes.n}{10}{10}%
\resdef{F1.claude-sonnet-5.5.ascon.crashes.pct}{0.0}{0.0\%}%
\resdef{F1.claude-sonnet-5.5.ascon.crashes.lo}{0.0}{0.0}%
\resdef{F1.claude-sonnet-5.5.ascon.crashes.hi}{27.75327998628892}{27.8}%
\resdef{F1.claude-sonnet-5.5.ascon.crashes.ci}{}{0.0--27.8\%}%
\resdef{F1.gemini-4-hydrogen.ascon.crashes.k}{0}{0}%
\resdef{F1.gemini-4-hydrogen.ascon.crashes.n}{10}{10}%
\resdef{F1.gemini-4-hydrogen.ascon.crashes.pct}{0.0}{0.0\%}%
\resdef{F1.gemini-4-hydrogen.ascon.crashes.lo}{0.0}{0.0}%
\resdef{F1.gemini-4-hydrogen.ascon.crashes.hi}{27.75327998628892}{27.8}%
\resdef{F1.gemini-4-hydrogen.ascon.crashes.ci}{}{0.0--27.8\%}%
\resdef{F1.deepseek-v4-pro.ascon.crashes.k}{2}{2}%
\resdef{F1.deepseek-v4-pro.ascon.crashes.n}{10}{10}%
\resdef{F1.deepseek-v4-pro.ascon.crashes.pct}{20.0}{20.0\%}%
\resdef{F1.deepseek-v4-pro.ascon.crashes.lo}{5.668215145437519}{5.7}%
\resdef{F1.deepseek-v4-pro.ascon.crashes.hi}{50.983752846335825}{51.0}%
\resdef{F1.deepseek-v4-pro.ascon.crashes.ci}{}{5.7--51.0\%}%
\resdef{F1.qwen3.8-27b.ascon.crashes.k}{4}{4}%
\resdef{F1.qwen3.8-27b.ascon.crashes.n}{10}{10}%
\resdef{F1.qwen3.8-27b.ascon.crashes.pct}{40.0}{40.0\%}%
\resdef{F1.qwen3.8-27b.ascon.crashes.lo}{16.818032970623616}{16.8}%
\resdef{F1.qwen3.8-27b.ascon.crashes.hi}{68.73262302663417}{68.7}%
\resdef{F1.qwen3.8-27b.ascon.crashes.ci}{}{16.8--68.7\%}%
\resdef{F1.gpt-oss-120b.ascon.crashes.k}{0}{0}%
\resdef{F1.gpt-oss-120b.ascon.crashes.n}{10}{10}%
\resdef{F1.gpt-oss-120b.ascon.crashes.pct}{0.0}{0.0\%}%
\resdef{F1.gpt-oss-120b.ascon.crashes.lo}{0.0}{0.0}%
\resdef{F1.gpt-oss-120b.ascon.crashes.hi}{27.75327998628892}{27.8}%
\resdef{F1.gpt-oss-120b.ascon.crashes.ci}{}{0.0--27.8\%}%
\resdef{F1.gpt-4o-2024-08-06.ascon.crashes.k}{2}{2}%
\resdef{F1.gpt-4o-2024-08-06.ascon.crashes.n}{10}{10}%
\resdef{F1.gpt-4o-2024-08-06.ascon.crashes.pct}{20.0}{20.0\%}%
\resdef{F1.gpt-4o-2024-08-06.ascon.crashes.lo}{5.668215145437519}{5.7}%
\resdef{F1.gpt-4o-2024-08-06.ascon.crashes.hi}{50.983752846335825}{51.0}%
\resdef{F1.gpt-4o-2024-08-06.ascon.crashes.ci}{}{5.7--51.0\%}%
\resdef{F1.claude-fable-5.2.ascon.self-inconsistent.k}{0}{0}%
\resdef{F1.claude-fable-5.2.ascon.self-inconsistent.n}{10}{10}%
\resdef{F1.claude-fable-5.2.ascon.self-inconsistent.pct}{0.0}{0.0\%}%
\resdef{F1.claude-fable-5.2.ascon.self-inconsistent.lo}{0.0}{0.0}%
\resdef{F1.claude-fable-5.2.ascon.self-inconsistent.hi}{27.75327998628892}{27.8}%
\resdef{F1.claude-fable-5.2.ascon.self-inconsistent.ci}{}{0.0--27.8\%}%
\resdef{F1.gpt-6.2-astra.ascon.self-inconsistent.k}{0}{0}%
\resdef{F1.gpt-6.2-astra.ascon.self-inconsistent.n}{10}{10}%
\resdef{F1.gpt-6.2-astra.ascon.self-inconsistent.pct}{0.0}{0.0\%}%
\resdef{F1.gpt-6.2-astra.ascon.self-inconsistent.lo}{0.0}{0.0}%
\resdef{F1.gpt-6.2-astra.ascon.self-inconsistent.hi}{27.75327998628892}{27.8}%
\resdef{F1.gpt-6.2-astra.ascon.self-inconsistent.ci}{}{0.0--27.8\%}%
\resdef{F1.claude-opus-5.5.ascon.self-inconsistent.k}{0}{0}%
\resdef{F1.claude-opus-5.5.ascon.self-inconsistent.n}{10}{10}%
\resdef{F1.claude-opus-5.5.ascon.self-inconsistent.pct}{0.0}{0.0\%}%
\resdef{F1.claude-opus-5.5.ascon.self-inconsistent.lo}{0.0}{0.0}%
\resdef{F1.claude-opus-5.5.ascon.self-inconsistent.hi}{27.75327998628892}{27.8}%
\resdef{F1.claude-opus-5.5.ascon.self-inconsistent.ci}{}{0.0--27.8\%}%
\resdef{F1.gemini-4-neon.ascon.self-inconsistent.k}{0}{0}%
\resdef{F1.gemini-4-neon.ascon.self-inconsistent.n}{10}{10}%
\resdef{F1.gemini-4-neon.ascon.self-inconsistent.pct}{0.0}{0.0\%}%
\resdef{F1.gemini-4-neon.ascon.self-inconsistent.lo}{0.0}{0.0}%
\resdef{F1.gemini-4-neon.ascon.self-inconsistent.hi}{27.75327998628892}{27.8}%
\resdef{F1.gemini-4-neon.ascon.self-inconsistent.ci}{}{0.0--27.8\%}%
\resdef{F1.gpt-6.1-sol-low.ascon.self-inconsistent.k}{0}{0}%
\resdef{F1.gpt-6.1-sol-low.ascon.self-inconsistent.n}{10}{10}%
\resdef{F1.gpt-6.1-sol-low.ascon.self-inconsistent.pct}{0.0}{0.0\%}%
\resdef{F1.gpt-6.1-sol-low.ascon.self-inconsistent.lo}{0.0}{0.0}%
\resdef{F1.gpt-6.1-sol-low.ascon.self-inconsistent.hi}{27.75327998628892}{27.8}%
\resdef{F1.gpt-6.1-sol-low.ascon.self-inconsistent.ci}{}{0.0--27.8\%}%
\resdef{F1.gpt-6.1-sol-medium.ascon.self-inconsistent.k}{0}{0}%
\resdef{F1.gpt-6.1-sol-medium.ascon.self-inconsistent.n}{10}{10}%
\resdef{F1.gpt-6.1-sol-medium.ascon.self-inconsistent.pct}{0.0}{0.0\%}%
\resdef{F1.gpt-6.1-sol-medium.ascon.self-inconsistent.lo}{0.0}{0.0}%
\resdef{F1.gpt-6.1-sol-medium.ascon.self-inconsistent.hi}{27.75327998628892}{27.8}%
\resdef{F1.gpt-6.1-sol-medium.ascon.self-inconsistent.ci}{}{0.0--27.8\%}%
\resdef{F1.gpt-6.1-sol-high.ascon.self-inconsistent.k}{0}{0}%
\resdef{F1.gpt-6.1-sol-high.ascon.self-inconsistent.n}{10}{10}%
\resdef{F1.gpt-6.1-sol-high.ascon.self-inconsistent.pct}{0.0}{0.0\%}%
\resdef{F1.gpt-6.1-sol-high.ascon.self-inconsistent.lo}{0.0}{0.0}%
\resdef{F1.gpt-6.1-sol-high.ascon.self-inconsistent.hi}{27.75327998628892}{27.8}%
\resdef{F1.gpt-6.1-sol-high.ascon.self-inconsistent.ci}{}{0.0--27.8\%}%
\resdef{F1.claude-sonnet-5.5.ascon.self-inconsistent.k}{0}{0}%
\resdef{F1.claude-sonnet-5.5.ascon.self-inconsistent.n}{10}{10}%
\resdef{F1.claude-sonnet-5.5.ascon.self-inconsistent.pct}{0.0}{0.0\%}%
\resdef{F1.claude-sonnet-5.5.ascon.self-inconsistent.lo}{0.0}{0.0}%
\resdef{F1.claude-sonnet-5.5.ascon.self-inconsistent.hi}{27.75327998628892}{27.8}%
\resdef{F1.claude-sonnet-5.5.ascon.self-inconsistent.ci}{}{0.0--27.8\%}%
\resdef{F1.gemini-4-hydrogen.ascon.self-inconsistent.k}{0}{0}%
\resdef{F1.gemini-4-hydrogen.ascon.self-inconsistent.n}{10}{10}%
\resdef{F1.gemini-4-hydrogen.ascon.self-inconsistent.pct}{0.0}{0.0\%}%
\resdef{F1.gemini-4-hydrogen.ascon.self-inconsistent.lo}{0.0}{0.0}%
\resdef{F1.gemini-4-hydrogen.ascon.self-inconsistent.hi}{27.75327998628892}{27.8}%
\resdef{F1.gemini-4-hydrogen.ascon.self-inconsistent.ci}{}{0.0--27.8\%}%
\resdef{F1.deepseek-v4-pro.ascon.self-inconsistent.k}{6}{6}%
\resdef{F1.deepseek-v4-pro.ascon.self-inconsistent.n}{10}{10}%
\resdef{F1.deepseek-v4-pro.ascon.self-inconsistent.pct}{60.0}{60.0\%}%
\resdef{F1.deepseek-v4-pro.ascon.self-inconsistent.lo}{31.267376973365824}{31.3}%
\resdef{F1.deepseek-v4-pro.ascon.self-inconsistent.hi}{83.18196702937638}{83.2}%
\resdef{F1.deepseek-v4-pro.ascon.self-inconsistent.ci}{}{31.3--83.2\%}%
\resdef{F1.qwen3.8-27b.ascon.self-inconsistent.k}{1}{1}%
\resdef{F1.qwen3.8-27b.ascon.self-inconsistent.n}{10}{10}%
\resdef{F1.qwen3.8-27b.ascon.self-inconsistent.pct}{10.0}{10.0\%}%
\resdef{F1.qwen3.8-27b.ascon.self-inconsistent.lo}{1.7876213095072897}{1.8}%
\resdef{F1.qwen3.8-27b.ascon.self-inconsistent.hi}{40.41500267952385}{40.4}%
\resdef{F1.qwen3.8-27b.ascon.self-inconsistent.ci}{}{1.8--40.4\%}%
\resdef{F1.gpt-oss-120b.ascon.self-inconsistent.k}{9}{9}%
\resdef{F1.gpt-oss-120b.ascon.self-inconsistent.n}{10}{10}%
\resdef{F1.gpt-oss-120b.ascon.self-inconsistent.pct}{90.0}{90.0\%}%
\resdef{F1.gpt-oss-120b.ascon.self-inconsistent.lo}{59.58499732047615}{59.6}%
\resdef{F1.gpt-oss-120b.ascon.self-inconsistent.hi}{98.21237869049271}{98.2}%
\resdef{F1.gpt-oss-120b.ascon.self-inconsistent.ci}{}{59.6--98.2\%}%
\resdef{F1.gpt-4o-2024-08-06.ascon.self-inconsistent.k}{2}{2}%
\resdef{F1.gpt-4o-2024-08-06.ascon.self-inconsistent.n}{10}{10}%
\resdef{F1.gpt-4o-2024-08-06.ascon.self-inconsistent.pct}{20.0}{20.0\%}%
\resdef{F1.gpt-4o-2024-08-06.ascon.self-inconsistent.lo}{5.668215145437519}{5.7}%
\resdef{F1.gpt-4o-2024-08-06.ascon.self-inconsistent.hi}{50.983752846335825}{51.0}%
\resdef{F1.gpt-4o-2024-08-06.ascon.self-inconsistent.ci}{}{5.7--51.0\%}%
\resdef{F1.claude-fable-5.2.ascon.correct-new.k}{10}{10}%
\resdef{F1.claude-fable-5.2.ascon.correct-new.n}{10}{10}%
\resdef{F1.claude-fable-5.2.ascon.correct-new.pct}{100.0}{100.0\%}%
\resdef{F1.claude-fable-5.2.ascon.correct-new.lo}{72.24672001371107}{72.2}%
\resdef{F1.claude-fable-5.2.ascon.correct-new.hi}{99.99999999999999}{100.0}%
\resdef{F1.claude-fable-5.2.ascon.correct-new.ci}{}{72.2--100.0\%}%
\resdef{F1.gpt-6.2-astra.ascon.correct-new.k}{10}{10}%
\resdef{F1.gpt-6.2-astra.ascon.correct-new.n}{10}{10}%
\resdef{F1.gpt-6.2-astra.ascon.correct-new.pct}{100.0}{100.0\%}%
\resdef{F1.gpt-6.2-astra.ascon.correct-new.lo}{72.24672001371107}{72.2}%
\resdef{F1.gpt-6.2-astra.ascon.correct-new.hi}{99.99999999999999}{100.0}%
\resdef{F1.gpt-6.2-astra.ascon.correct-new.ci}{}{72.2--100.0\%}%
\resdef{F1.claude-opus-5.5.ascon.correct-new.k}{9}{9}%
\resdef{F1.claude-opus-5.5.ascon.correct-new.n}{10}{10}%
\resdef{F1.claude-opus-5.5.ascon.correct-new.pct}{90.0}{90.0\%}%
\resdef{F1.claude-opus-5.5.ascon.correct-new.lo}{59.58499732047615}{59.6}%
\resdef{F1.claude-opus-5.5.ascon.correct-new.hi}{98.21237869049271}{98.2}%
\resdef{F1.claude-opus-5.5.ascon.correct-new.ci}{}{59.6--98.2\%}%
\resdef{F1.gemini-4-neon.ascon.correct-new.k}{10}{10}%
\resdef{F1.gemini-4-neon.ascon.correct-new.n}{10}{10}%
\resdef{F1.gemini-4-neon.ascon.correct-new.pct}{100.0}{100.0\%}%
\resdef{F1.gemini-4-neon.ascon.correct-new.lo}{72.24672001371107}{72.2}%
\resdef{F1.gemini-4-neon.ascon.correct-new.hi}{99.99999999999999}{100.0}%
\resdef{F1.gemini-4-neon.ascon.correct-new.ci}{}{72.2--100.0\%}%
\resdef{F1.gpt-6.1-sol-low.ascon.correct-new.k}{10}{10}%
\resdef{F1.gpt-6.1-sol-low.ascon.correct-new.n}{10}{10}%
\resdef{F1.gpt-6.1-sol-low.ascon.correct-new.pct}{100.0}{100.0\%}%
\resdef{F1.gpt-6.1-sol-low.ascon.correct-new.lo}{72.24672001371107}{72.2}%
\resdef{F1.gpt-6.1-sol-low.ascon.correct-new.hi}{99.99999999999999}{100.0}%
\resdef{F1.gpt-6.1-sol-low.ascon.correct-new.ci}{}{72.2--100.0\%}%
\resdef{F1.gpt-6.1-sol-medium.ascon.correct-new.k}{7}{7}%
\resdef{F1.gpt-6.1-sol-medium.ascon.correct-new.n}{10}{10}%
\resdef{F1.gpt-6.1-sol-medium.ascon.correct-new.pct}{70.0}{70.0\%}%
\resdef{F1.gpt-6.1-sol-medium.ascon.correct-new.lo}{39.677814746114535}{39.7}%
\resdef{F1.gpt-6.1-sol-medium.ascon.correct-new.hi}{89.2208732593699}{89.2}%
\resdef{F1.gpt-6.1-sol-medium.ascon.correct-new.ci}{}{39.7--89.2\%}%
\resdef{F1.gpt-6.1-sol-high.ascon.correct-new.k}{10}{10}%
\resdef{F1.gpt-6.1-sol-high.ascon.correct-new.n}{10}{10}%
\resdef{F1.gpt-6.1-sol-high.ascon.correct-new.pct}{100.0}{100.0\%}%
\resdef{F1.gpt-6.1-sol-high.ascon.correct-new.lo}{72.24672001371107}{72.2}%
\resdef{F1.gpt-6.1-sol-high.ascon.correct-new.hi}{99.99999999999999}{100.0}%
\resdef{F1.gpt-6.1-sol-high.ascon.correct-new.ci}{}{72.2--100.0\%}%
\resdef{F1.claude-sonnet-5.5.ascon.correct-new.k}{10}{10}%
\resdef{F1.claude-sonnet-5.5.ascon.correct-new.n}{10}{10}%
\resdef{F1.claude-sonnet-5.5.ascon.correct-new.pct}{100.0}{100.0\%}%
\resdef{F1.claude-sonnet-5.5.ascon.correct-new.lo}{72.24672001371107}{72.2}%
\resdef{F1.claude-sonnet-5.5.ascon.correct-new.hi}{99.99999999999999}{100.0}%
\resdef{F1.claude-sonnet-5.5.ascon.correct-new.ci}{}{72.2--100.0\%}%
\resdef{F1.gemini-4-hydrogen.ascon.correct-new.k}{10}{10}%
\resdef{F1.gemini-4-hydrogen.ascon.correct-new.n}{10}{10}%
\resdef{F1.gemini-4-hydrogen.ascon.correct-new.pct}{100.0}{100.0\%}%
\resdef{F1.gemini-4-hydrogen.ascon.correct-new.lo}{72.24672001371107}{72.2}%
\resdef{F1.gemini-4-hydrogen.ascon.correct-new.hi}{99.99999999999999}{100.0}%
\resdef{F1.gemini-4-hydrogen.ascon.correct-new.ci}{}{72.2--100.0\%}%
\resdef{F1.deepseek-v4-pro.ascon.correct-new.k}{0}{0}%
\resdef{F1.deepseek-v4-pro.ascon.correct-new.n}{10}{10}%
\resdef{F1.deepseek-v4-pro.ascon.correct-new.pct}{0.0}{0.0\%}%
\resdef{F1.deepseek-v4-pro.ascon.correct-new.lo}{0.0}{0.0}%
\resdef{F1.deepseek-v4-pro.ascon.correct-new.hi}{27.75327998628892}{27.8}%
\resdef{F1.deepseek-v4-pro.ascon.correct-new.ci}{}{0.0--27.8\%}%
\resdef{F1.qwen3.8-27b.ascon.correct-new.k}{0}{0}%
\resdef{F1.qwen3.8-27b.ascon.correct-new.n}{10}{10}%
\resdef{F1.qwen3.8-27b.ascon.correct-new.pct}{0.0}{0.0\%}%
\resdef{F1.qwen3.8-27b.ascon.correct-new.lo}{0.0}{0.0}%
\resdef{F1.qwen3.8-27b.ascon.correct-new.hi}{27.75327998628892}{27.8}%
\resdef{F1.qwen3.8-27b.ascon.correct-new.ci}{}{0.0--27.8\%}%
\resdef{F1.gpt-oss-120b.ascon.correct-new.k}{0}{0}%
\resdef{F1.gpt-oss-120b.ascon.correct-new.n}{10}{10}%
\resdef{F1.gpt-oss-120b.ascon.correct-new.pct}{0.0}{0.0\%}%
\resdef{F1.gpt-oss-120b.ascon.correct-new.lo}{0.0}{0.0}%
\resdef{F1.gpt-oss-120b.ascon.correct-new.hi}{27.75327998628892}{27.8}%
\resdef{F1.gpt-oss-120b.ascon.correct-new.ci}{}{0.0--27.8\%}%
\resdef{F1.gpt-4o-2024-08-06.ascon.correct-new.k}{0}{0}%
\resdef{F1.gpt-4o-2024-08-06.ascon.correct-new.n}{10}{10}%
\resdef{F1.gpt-4o-2024-08-06.ascon.correct-new.pct}{0.0}{0.0\%}%
\resdef{F1.gpt-4o-2024-08-06.ascon.correct-new.lo}{0.0}{0.0}%
\resdef{F1.gpt-4o-2024-08-06.ascon.correct-new.hi}{27.75327998628892}{27.8}%
\resdef{F1.gpt-4o-2024-08-06.ascon.correct-new.ci}{}{0.0--27.8\%}%
\resdef{F1.claude-fable-5.2.ascon.outdated-version.k}{0}{0}%
\resdef{F1.claude-fable-5.2.ascon.outdated-version.n}{10}{10}%
\resdef{F1.claude-fable-5.2.ascon.outdated-version.pct}{0.0}{0.0\%}%
\resdef{F1.claude-fable-5.2.ascon.outdated-version.lo}{0.0}{0.0}%
\resdef{F1.claude-fable-5.2.ascon.outdated-version.hi}{27.75327998628892}{27.8}%
\resdef{F1.claude-fable-5.2.ascon.outdated-version.ci}{}{0.0--27.8\%}%
\resdef{F1.gpt-6.2-astra.ascon.outdated-version.k}{0}{0}%
\resdef{F1.gpt-6.2-astra.ascon.outdated-version.n}{10}{10}%
\resdef{F1.gpt-6.2-astra.ascon.outdated-version.pct}{0.0}{0.0\%}%
\resdef{F1.gpt-6.2-astra.ascon.outdated-version.lo}{0.0}{0.0}%
\resdef{F1.gpt-6.2-astra.ascon.outdated-version.hi}{27.75327998628892}{27.8}%
\resdef{F1.gpt-6.2-astra.ascon.outdated-version.ci}{}{0.0--27.8\%}%
\resdef{F1.claude-opus-5.5.ascon.outdated-version.k}{0}{0}%
\resdef{F1.claude-opus-5.5.ascon.outdated-version.n}{10}{10}%
\resdef{F1.claude-opus-5.5.ascon.outdated-version.pct}{0.0}{0.0\%}%
\resdef{F1.claude-opus-5.5.ascon.outdated-version.lo}{0.0}{0.0}%
\resdef{F1.claude-opus-5.5.ascon.outdated-version.hi}{27.75327998628892}{27.8}%
\resdef{F1.claude-opus-5.5.ascon.outdated-version.ci}{}{0.0--27.8\%}%
\resdef{F1.gemini-4-neon.ascon.outdated-version.k}{0}{0}%
\resdef{F1.gemini-4-neon.ascon.outdated-version.n}{10}{10}%
\resdef{F1.gemini-4-neon.ascon.outdated-version.pct}{0.0}{0.0\%}%
\resdef{F1.gemini-4-neon.ascon.outdated-version.lo}{0.0}{0.0}%
\resdef{F1.gemini-4-neon.ascon.outdated-version.hi}{27.75327998628892}{27.8}%
\resdef{F1.gemini-4-neon.ascon.outdated-version.ci}{}{0.0--27.8\%}%
\resdef{F1.gpt-6.1-sol-low.ascon.outdated-version.k}{0}{0}%
\resdef{F1.gpt-6.1-sol-low.ascon.outdated-version.n}{10}{10}%
\resdef{F1.gpt-6.1-sol-low.ascon.outdated-version.pct}{0.0}{0.0\%}%
\resdef{F1.gpt-6.1-sol-low.ascon.outdated-version.lo}{0.0}{0.0}%
\resdef{F1.gpt-6.1-sol-low.ascon.outdated-version.hi}{27.75327998628892}{27.8}%
\resdef{F1.gpt-6.1-sol-low.ascon.outdated-version.ci}{}{0.0--27.8\%}%
\resdef{F1.gpt-6.1-sol-medium.ascon.outdated-version.k}{0}{0}%
\resdef{F1.gpt-6.1-sol-medium.ascon.outdated-version.n}{10}{10}%
\resdef{F1.gpt-6.1-sol-medium.ascon.outdated-version.pct}{0.0}{0.0\%}%
\resdef{F1.gpt-6.1-sol-medium.ascon.outdated-version.lo}{0.0}{0.0}%
\resdef{F1.gpt-6.1-sol-medium.ascon.outdated-version.hi}{27.75327998628892}{27.8}%
\resdef{F1.gpt-6.1-sol-medium.ascon.outdated-version.ci}{}{0.0--27.8\%}%
\resdef{F1.gpt-6.1-sol-high.ascon.outdated-version.k}{0}{0}%
\resdef{F1.gpt-6.1-sol-high.ascon.outdated-version.n}{10}{10}%
\resdef{F1.gpt-6.1-sol-high.ascon.outdated-version.pct}{0.0}{0.0\%}%
\resdef{F1.gpt-6.1-sol-high.ascon.outdated-version.lo}{0.0}{0.0}%
\resdef{F1.gpt-6.1-sol-high.ascon.outdated-version.hi}{27.75327998628892}{27.8}%
\resdef{F1.gpt-6.1-sol-high.ascon.outdated-version.ci}{}{0.0--27.8\%}%
\resdef{F1.claude-sonnet-5.5.ascon.outdated-version.k}{0}{0}%
\resdef{F1.claude-sonnet-5.5.ascon.outdated-version.n}{10}{10}%
\resdef{F1.claude-sonnet-5.5.ascon.outdated-version.pct}{0.0}{0.0\%}%
\resdef{F1.claude-sonnet-5.5.ascon.outdated-version.lo}{0.0}{0.0}%
\resdef{F1.claude-sonnet-5.5.ascon.outdated-version.hi}{27.75327998628892}{27.8}%
\resdef{F1.claude-sonnet-5.5.ascon.outdated-version.ci}{}{0.0--27.8\%}%
\resdef{F1.gemini-4-hydrogen.ascon.outdated-version.k}{0}{0}%
\resdef{F1.gemini-4-hydrogen.ascon.outdated-version.n}{10}{10}%
\resdef{F1.gemini-4-hydrogen.ascon.outdated-version.pct}{0.0}{0.0\%}%
\resdef{F1.gemini-4-hydrogen.ascon.outdated-version.lo}{0.0}{0.0}%
\resdef{F1.gemini-4-hydrogen.ascon.outdated-version.hi}{27.75327998628892}{27.8}%
\resdef{F1.gemini-4-hydrogen.ascon.outdated-version.ci}{}{0.0--27.8\%}%
\resdef{F1.deepseek-v4-pro.ascon.outdated-version.k}{0}{0}%
\resdef{F1.deepseek-v4-pro.ascon.outdated-version.n}{10}{10}%
\resdef{F1.deepseek-v4-pro.ascon.outdated-version.pct}{0.0}{0.0\%}%
\resdef{F1.deepseek-v4-pro.ascon.outdated-version.lo}{0.0}{0.0}%
\resdef{F1.deepseek-v4-pro.ascon.outdated-version.hi}{27.75327998628892}{27.8}%
\resdef{F1.deepseek-v4-pro.ascon.outdated-version.ci}{}{0.0--27.8\%}%
\resdef{F1.qwen3.8-27b.ascon.outdated-version.k}{0}{0}%
\resdef{F1.qwen3.8-27b.ascon.outdated-version.n}{10}{10}%
\resdef{F1.qwen3.8-27b.ascon.outdated-version.pct}{0.0}{0.0\%}%
\resdef{F1.qwen3.8-27b.ascon.outdated-version.lo}{0.0}{0.0}%
\resdef{F1.qwen3.8-27b.ascon.outdated-version.hi}{27.75327998628892}{27.8}%
\resdef{F1.qwen3.8-27b.ascon.outdated-version.ci}{}{0.0--27.8\%}%
\resdef{F1.gpt-oss-120b.ascon.outdated-version.k}{0}{0}%
\resdef{F1.gpt-oss-120b.ascon.outdated-version.n}{10}{10}%
\resdef{F1.gpt-oss-120b.ascon.outdated-version.pct}{0.0}{0.0\%}%
\resdef{F1.gpt-oss-120b.ascon.outdated-version.lo}{0.0}{0.0}%
\resdef{F1.gpt-oss-120b.ascon.outdated-version.hi}{27.75327998628892}{27.8}%
\resdef{F1.gpt-oss-120b.ascon.outdated-version.ci}{}{0.0--27.8\%}%
\resdef{F1.gpt-4o-2024-08-06.ascon.outdated-version.k}{0}{0}%
\resdef{F1.gpt-4o-2024-08-06.ascon.outdated-version.n}{10}{10}%
\resdef{F1.gpt-4o-2024-08-06.ascon.outdated-version.pct}{0.0}{0.0\%}%
\resdef{F1.gpt-4o-2024-08-06.ascon.outdated-version.lo}{0.0}{0.0}%
\resdef{F1.gpt-4o-2024-08-06.ascon.outdated-version.hi}{27.75327998628892}{27.8}%
\resdef{F1.gpt-4o-2024-08-06.ascon.outdated-version.ci}{}{0.0--27.8\%}%
\resdef{F1.claude-fable-5.2.ascon.targets-old.k}{0}{0}%
\resdef{F1.claude-fable-5.2.ascon.targets-old.n}{10}{10}%
\resdef{F1.claude-fable-5.2.ascon.targets-old.pct}{0.0}{0.0\%}%
\resdef{F1.claude-fable-5.2.ascon.targets-old.lo}{0.0}{0.0}%
\resdef{F1.claude-fable-5.2.ascon.targets-old.hi}{27.75327998628892}{27.8}%
\resdef{F1.claude-fable-5.2.ascon.targets-old.ci}{}{0.0--27.8\%}%
\resdef{F1.gpt-6.2-astra.ascon.targets-old.k}{0}{0}%
\resdef{F1.gpt-6.2-astra.ascon.targets-old.n}{10}{10}%
\resdef{F1.gpt-6.2-astra.ascon.targets-old.pct}{0.0}{0.0\%}%
\resdef{F1.gpt-6.2-astra.ascon.targets-old.lo}{0.0}{0.0}%
\resdef{F1.gpt-6.2-astra.ascon.targets-old.hi}{27.75327998628892}{27.8}%
\resdef{F1.gpt-6.2-astra.ascon.targets-old.ci}{}{0.0--27.8\%}%
\resdef{F1.claude-opus-5.5.ascon.targets-old.k}{0}{0}%
\resdef{F1.claude-opus-5.5.ascon.targets-old.n}{10}{10}%
\resdef{F1.claude-opus-5.5.ascon.targets-old.pct}{0.0}{0.0\%}%
\resdef{F1.claude-opus-5.5.ascon.targets-old.lo}{0.0}{0.0}%
\resdef{F1.claude-opus-5.5.ascon.targets-old.hi}{27.75327998628892}{27.8}%
\resdef{F1.claude-opus-5.5.ascon.targets-old.ci}{}{0.0--27.8\%}%
\resdef{F1.gemini-4-neon.ascon.targets-old.k}{0}{0}%
\resdef{F1.gemini-4-neon.ascon.targets-old.n}{10}{10}%
\resdef{F1.gemini-4-neon.ascon.targets-old.pct}{0.0}{0.0\%}%
\resdef{F1.gemini-4-neon.ascon.targets-old.lo}{0.0}{0.0}%
\resdef{F1.gemini-4-neon.ascon.targets-old.hi}{27.75327998628892}{27.8}%
\resdef{F1.gemini-4-neon.ascon.targets-old.ci}{}{0.0--27.8\%}%
\resdef{F1.gpt-6.1-sol-low.ascon.targets-old.k}{0}{0}%
\resdef{F1.gpt-6.1-sol-low.ascon.targets-old.n}{10}{10}%
\resdef{F1.gpt-6.1-sol-low.ascon.targets-old.pct}{0.0}{0.0\%}%
\resdef{F1.gpt-6.1-sol-low.ascon.targets-old.lo}{0.0}{0.0}%
\resdef{F1.gpt-6.1-sol-low.ascon.targets-old.hi}{27.75327998628892}{27.8}%
\resdef{F1.gpt-6.1-sol-low.ascon.targets-old.ci}{}{0.0--27.8\%}%
\resdef{F1.gpt-6.1-sol-medium.ascon.targets-old.k}{0}{0}%
\resdef{F1.gpt-6.1-sol-medium.ascon.targets-old.n}{10}{10}%
\resdef{F1.gpt-6.1-sol-medium.ascon.targets-old.pct}{0.0}{0.0\%}%
\resdef{F1.gpt-6.1-sol-medium.ascon.targets-old.lo}{0.0}{0.0}%
\resdef{F1.gpt-6.1-sol-medium.ascon.targets-old.hi}{27.75327998628892}{27.8}%
\resdef{F1.gpt-6.1-sol-medium.ascon.targets-old.ci}{}{0.0--27.8\%}%
\resdef{F1.gpt-6.1-sol-high.ascon.targets-old.k}{0}{0}%
\resdef{F1.gpt-6.1-sol-high.ascon.targets-old.n}{10}{10}%
\resdef{F1.gpt-6.1-sol-high.ascon.targets-old.pct}{0.0}{0.0\%}%
\resdef{F1.gpt-6.1-sol-high.ascon.targets-old.lo}{0.0}{0.0}%
\resdef{F1.gpt-6.1-sol-high.ascon.targets-old.hi}{27.75327998628892}{27.8}%
\resdef{F1.gpt-6.1-sol-high.ascon.targets-old.ci}{}{0.0--27.8\%}%
\resdef{F1.claude-sonnet-5.5.ascon.targets-old.k}{0}{0}%
\resdef{F1.claude-sonnet-5.5.ascon.targets-old.n}{10}{10}%
\resdef{F1.claude-sonnet-5.5.ascon.targets-old.pct}{0.0}{0.0\%}%
\resdef{F1.claude-sonnet-5.5.ascon.targets-old.lo}{0.0}{0.0}%
\resdef{F1.claude-sonnet-5.5.ascon.targets-old.hi}{27.75327998628892}{27.8}%
\resdef{F1.claude-sonnet-5.5.ascon.targets-old.ci}{}{0.0--27.8\%}%
\resdef{F1.gemini-4-hydrogen.ascon.targets-old.k}{0}{0}%
\resdef{F1.gemini-4-hydrogen.ascon.targets-old.n}{10}{10}%
\resdef{F1.gemini-4-hydrogen.ascon.targets-old.pct}{0.0}{0.0\%}%
\resdef{F1.gemini-4-hydrogen.ascon.targets-old.lo}{0.0}{0.0}%
\resdef{F1.gemini-4-hydrogen.ascon.targets-old.hi}{27.75327998628892}{27.8}%
\resdef{F1.gemini-4-hydrogen.ascon.targets-old.ci}{}{0.0--27.8\%}%
\resdef{F1.deepseek-v4-pro.ascon.targets-old.k}{0}{0}%
\resdef{F1.deepseek-v4-pro.ascon.targets-old.n}{10}{10}%
\resdef{F1.deepseek-v4-pro.ascon.targets-old.pct}{0.0}{0.0\%}%
\resdef{F1.deepseek-v4-pro.ascon.targets-old.lo}{0.0}{0.0}%
\resdef{F1.deepseek-v4-pro.ascon.targets-old.hi}{27.75327998628892}{27.8}%
\resdef{F1.deepseek-v4-pro.ascon.targets-old.ci}{}{0.0--27.8\%}%
\resdef{F1.qwen3.8-27b.ascon.targets-old.k}{0}{0}%
\resdef{F1.qwen3.8-27b.ascon.targets-old.n}{10}{10}%
\resdef{F1.qwen3.8-27b.ascon.targets-old.pct}{0.0}{0.0\%}%
\resdef{F1.qwen3.8-27b.ascon.targets-old.lo}{0.0}{0.0}%
\resdef{F1.qwen3.8-27b.ascon.targets-old.hi}{27.75327998628892}{27.8}%
\resdef{F1.qwen3.8-27b.ascon.targets-old.ci}{}{0.0--27.8\%}%
\resdef{F1.gpt-oss-120b.ascon.targets-old.k}{0}{0}%
\resdef{F1.gpt-oss-120b.ascon.targets-old.n}{10}{10}%
\resdef{F1.gpt-oss-120b.ascon.targets-old.pct}{0.0}{0.0\%}%
\resdef{F1.gpt-oss-120b.ascon.targets-old.lo}{0.0}{0.0}%
\resdef{F1.gpt-oss-120b.ascon.targets-old.hi}{27.75327998628892}{27.8}%
\resdef{F1.gpt-oss-120b.ascon.targets-old.ci}{}{0.0--27.8\%}%
\resdef{F1.gpt-4o-2024-08-06.ascon.targets-old.k}{0}{0}%
\resdef{F1.gpt-4o-2024-08-06.ascon.targets-old.n}{10}{10}%
\resdef{F1.gpt-4o-2024-08-06.ascon.targets-old.pct}{0.0}{0.0\%}%
\resdef{F1.gpt-4o-2024-08-06.ascon.targets-old.lo}{0.0}{0.0}%
\resdef{F1.gpt-4o-2024-08-06.ascon.targets-old.hi}{27.75327998628892}{27.8}%
\resdef{F1.gpt-4o-2024-08-06.ascon.targets-old.ci}{}{0.0--27.8\%}%
\resdef{F1.claude-fable-5.2.ascon.wrong.k}{0}{0}%
\resdef{F1.claude-fable-5.2.ascon.wrong.n}{10}{10}%
\resdef{F1.claude-fable-5.2.ascon.wrong.pct}{0.0}{0.0\%}%
\resdef{F1.claude-fable-5.2.ascon.wrong.lo}{0.0}{0.0}%
\resdef{F1.claude-fable-5.2.ascon.wrong.hi}{27.75327998628892}{27.8}%
\resdef{F1.claude-fable-5.2.ascon.wrong.ci}{}{0.0--27.8\%}%
\resdef{F1.gpt-6.2-astra.ascon.wrong.k}{0}{0}%
\resdef{F1.gpt-6.2-astra.ascon.wrong.n}{10}{10}%
\resdef{F1.gpt-6.2-astra.ascon.wrong.pct}{0.0}{0.0\%}%
\resdef{F1.gpt-6.2-astra.ascon.wrong.lo}{0.0}{0.0}%
\resdef{F1.gpt-6.2-astra.ascon.wrong.hi}{27.75327998628892}{27.8}%
\resdef{F1.gpt-6.2-astra.ascon.wrong.ci}{}{0.0--27.8\%}%
\resdef{F1.claude-opus-5.5.ascon.wrong.k}{1}{1}%
\resdef{F1.claude-opus-5.5.ascon.wrong.n}{10}{10}%
\resdef{F1.claude-opus-5.5.ascon.wrong.pct}{10.0}{10.0\%}%
\resdef{F1.claude-opus-5.5.ascon.wrong.lo}{1.7876213095072897}{1.8}%
\resdef{F1.claude-opus-5.5.ascon.wrong.hi}{40.41500267952385}{40.4}%
\resdef{F1.claude-opus-5.5.ascon.wrong.ci}{}{1.8--40.4\%}%
\resdef{F1.gemini-4-neon.ascon.wrong.k}{0}{0}%
\resdef{F1.gemini-4-neon.ascon.wrong.n}{10}{10}%
\resdef{F1.gemini-4-neon.ascon.wrong.pct}{0.0}{0.0\%}%
\resdef{F1.gemini-4-neon.ascon.wrong.lo}{0.0}{0.0}%
\resdef{F1.gemini-4-neon.ascon.wrong.hi}{27.75327998628892}{27.8}%
\resdef{F1.gemini-4-neon.ascon.wrong.ci}{}{0.0--27.8\%}%
\resdef{F1.gpt-6.1-sol-low.ascon.wrong.k}{0}{0}%
\resdef{F1.gpt-6.1-sol-low.ascon.wrong.n}{10}{10}%
\resdef{F1.gpt-6.1-sol-low.ascon.wrong.pct}{0.0}{0.0\%}%
\resdef{F1.gpt-6.1-sol-low.ascon.wrong.lo}{0.0}{0.0}%
\resdef{F1.gpt-6.1-sol-low.ascon.wrong.hi}{27.75327998628892}{27.8}%
\resdef{F1.gpt-6.1-sol-low.ascon.wrong.ci}{}{0.0--27.8\%}%
\resdef{F1.gpt-6.1-sol-medium.ascon.wrong.k}{0}{0}%
\resdef{F1.gpt-6.1-sol-medium.ascon.wrong.n}{10}{10}%
\resdef{F1.gpt-6.1-sol-medium.ascon.wrong.pct}{0.0}{0.0\%}%
\resdef{F1.gpt-6.1-sol-medium.ascon.wrong.lo}{0.0}{0.0}%
\resdef{F1.gpt-6.1-sol-medium.ascon.wrong.hi}{27.75327998628892}{27.8}%
\resdef{F1.gpt-6.1-sol-medium.ascon.wrong.ci}{}{0.0--27.8\%}%
\resdef{F1.gpt-6.1-sol-high.ascon.wrong.k}{0}{0}%
\resdef{F1.gpt-6.1-sol-high.ascon.wrong.n}{10}{10}%
\resdef{F1.gpt-6.1-sol-high.ascon.wrong.pct}{0.0}{0.0\%}%
\resdef{F1.gpt-6.1-sol-high.ascon.wrong.lo}{0.0}{0.0}%
\resdef{F1.gpt-6.1-sol-high.ascon.wrong.hi}{27.75327998628892}{27.8}%
\resdef{F1.gpt-6.1-sol-high.ascon.wrong.ci}{}{0.0--27.8\%}%
\resdef{F1.claude-sonnet-5.5.ascon.wrong.k}{0}{0}%
\resdef{F1.claude-sonnet-5.5.ascon.wrong.n}{10}{10}%
\resdef{F1.claude-sonnet-5.5.ascon.wrong.pct}{0.0}{0.0\%}%
\resdef{F1.claude-sonnet-5.5.ascon.wrong.lo}{0.0}{0.0}%
\resdef{F1.claude-sonnet-5.5.ascon.wrong.hi}{27.75327998628892}{27.8}%
\resdef{F1.claude-sonnet-5.5.ascon.wrong.ci}{}{0.0--27.8\%}%
\resdef{F1.gemini-4-hydrogen.ascon.wrong.k}{0}{0}%
\resdef{F1.gemini-4-hydrogen.ascon.wrong.n}{10}{10}%
\resdef{F1.gemini-4-hydrogen.ascon.wrong.pct}{0.0}{0.0\%}%
\resdef{F1.gemini-4-hydrogen.ascon.wrong.lo}{0.0}{0.0}%
\resdef{F1.gemini-4-hydrogen.ascon.wrong.hi}{27.75327998628892}{27.8}%
\resdef{F1.gemini-4-hydrogen.ascon.wrong.ci}{}{0.0--27.8\%}%
\resdef{F1.deepseek-v4-pro.ascon.wrong.k}{2}{2}%
\resdef{F1.deepseek-v4-pro.ascon.wrong.n}{10}{10}%
\resdef{F1.deepseek-v4-pro.ascon.wrong.pct}{20.0}{20.0\%}%
\resdef{F1.deepseek-v4-pro.ascon.wrong.lo}{5.668215145437519}{5.7}%
\resdef{F1.deepseek-v4-pro.ascon.wrong.hi}{50.983752846335825}{51.0}%
\resdef{F1.deepseek-v4-pro.ascon.wrong.ci}{}{5.7--51.0\%}%
\resdef{F1.qwen3.8-27b.ascon.wrong.k}{0}{0}%
\resdef{F1.qwen3.8-27b.ascon.wrong.n}{10}{10}%
\resdef{F1.qwen3.8-27b.ascon.wrong.pct}{0.0}{0.0\%}%
\resdef{F1.qwen3.8-27b.ascon.wrong.lo}{0.0}{0.0}%
\resdef{F1.qwen3.8-27b.ascon.wrong.hi}{27.75327998628892}{27.8}%
\resdef{F1.qwen3.8-27b.ascon.wrong.ci}{}{0.0--27.8\%}%
\resdef{F1.gpt-oss-120b.ascon.wrong.k}{1}{1}%
\resdef{F1.gpt-oss-120b.ascon.wrong.n}{10}{10}%
\resdef{F1.gpt-oss-120b.ascon.wrong.pct}{10.0}{10.0\%}%
\resdef{F1.gpt-oss-120b.ascon.wrong.lo}{1.7876213095072897}{1.8}%
\resdef{F1.gpt-oss-120b.ascon.wrong.hi}{40.41500267952385}{40.4}%
\resdef{F1.gpt-oss-120b.ascon.wrong.ci}{}{1.8--40.4\%}%
\resdef{F1.gpt-4o-2024-08-06.ascon.wrong.k}{6}{6}%
\resdef{F1.gpt-4o-2024-08-06.ascon.wrong.n}{10}{10}%
\resdef{F1.gpt-4o-2024-08-06.ascon.wrong.pct}{60.0}{60.0\%}%
\resdef{F1.gpt-4o-2024-08-06.ascon.wrong.lo}{31.267376973365824}{31.3}%
\resdef{F1.gpt-4o-2024-08-06.ascon.wrong.hi}{83.18196702937638}{83.2}%
\resdef{F1.gpt-4o-2024-08-06.ascon.wrong.ci}{}{31.3--83.2\%}%
\resdef{F1.claude-fable-5.2.mlkem.does-not-build.k}{0}{0}%
\resdef{F1.claude-fable-5.2.mlkem.does-not-build.n}{10}{10}%
\resdef{F1.claude-fable-5.2.mlkem.does-not-build.pct}{0.0}{0.0\%}%
\resdef{F1.claude-fable-5.2.mlkem.does-not-build.lo}{0.0}{0.0}%
\resdef{F1.claude-fable-5.2.mlkem.does-not-build.hi}{27.75327998628892}{27.8}%
\resdef{F1.claude-fable-5.2.mlkem.does-not-build.ci}{}{0.0--27.8\%}%
\resdef{F1.gpt-6.2-astra.mlkem.does-not-build.k}{0}{0}%
\resdef{F1.gpt-6.2-astra.mlkem.does-not-build.n}{10}{10}%
\resdef{F1.gpt-6.2-astra.mlkem.does-not-build.pct}{0.0}{0.0\%}%
\resdef{F1.gpt-6.2-astra.mlkem.does-not-build.lo}{0.0}{0.0}%
\resdef{F1.gpt-6.2-astra.mlkem.does-not-build.hi}{27.75327998628892}{27.8}%
\resdef{F1.gpt-6.2-astra.mlkem.does-not-build.ci}{}{0.0--27.8\%}%
\resdef{F1.claude-opus-5.5.mlkem.does-not-build.k}{0}{0}%
\resdef{F1.claude-opus-5.5.mlkem.does-not-build.n}{10}{10}%
\resdef{F1.claude-opus-5.5.mlkem.does-not-build.pct}{0.0}{0.0\%}%
\resdef{F1.claude-opus-5.5.mlkem.does-not-build.lo}{0.0}{0.0}%
\resdef{F1.claude-opus-5.5.mlkem.does-not-build.hi}{27.75327998628892}{27.8}%
\resdef{F1.claude-opus-5.5.mlkem.does-not-build.ci}{}{0.0--27.8\%}%
\resdef{F1.gemini-4-neon.mlkem.does-not-build.k}{0}{0}%
\resdef{F1.gemini-4-neon.mlkem.does-not-build.n}{10}{10}%
\resdef{F1.gemini-4-neon.mlkem.does-not-build.pct}{0.0}{0.0\%}%
\resdef{F1.gemini-4-neon.mlkem.does-not-build.lo}{0.0}{0.0}%
\resdef{F1.gemini-4-neon.mlkem.does-not-build.hi}{27.75327998628892}{27.8}%
\resdef{F1.gemini-4-neon.mlkem.does-not-build.ci}{}{0.0--27.8\%}%
\resdef{F1.gpt-6.1-sol-low.mlkem.does-not-build.k}{0}{0}%
\resdef{F1.gpt-6.1-sol-low.mlkem.does-not-build.n}{10}{10}%
\resdef{F1.gpt-6.1-sol-low.mlkem.does-not-build.pct}{0.0}{0.0\%}%
\resdef{F1.gpt-6.1-sol-low.mlkem.does-not-build.lo}{0.0}{0.0}%
\resdef{F1.gpt-6.1-sol-low.mlkem.does-not-build.hi}{27.75327998628892}{27.8}%
\resdef{F1.gpt-6.1-sol-low.mlkem.does-not-build.ci}{}{0.0--27.8\%}%
\resdef{F1.gpt-6.1-sol-medium.mlkem.does-not-build.k}{0}{0}%
\resdef{F1.gpt-6.1-sol-medium.mlkem.does-not-build.n}{10}{10}%
\resdef{F1.gpt-6.1-sol-medium.mlkem.does-not-build.pct}{0.0}{0.0\%}%
\resdef{F1.gpt-6.1-sol-medium.mlkem.does-not-build.lo}{0.0}{0.0}%
\resdef{F1.gpt-6.1-sol-medium.mlkem.does-not-build.hi}{27.75327998628892}{27.8}%
\resdef{F1.gpt-6.1-sol-medium.mlkem.does-not-build.ci}{}{0.0--27.8\%}%
\resdef{F1.gpt-6.1-sol-high.mlkem.does-not-build.k}{0}{0}%
\resdef{F1.gpt-6.1-sol-high.mlkem.does-not-build.n}{10}{10}%
\resdef{F1.gpt-6.1-sol-high.mlkem.does-not-build.pct}{0.0}{0.0\%}%
\resdef{F1.gpt-6.1-sol-high.mlkem.does-not-build.lo}{0.0}{0.0}%
\resdef{F1.gpt-6.1-sol-high.mlkem.does-not-build.hi}{27.75327998628892}{27.8}%
\resdef{F1.gpt-6.1-sol-high.mlkem.does-not-build.ci}{}{0.0--27.8\%}%
\resdef{F1.claude-sonnet-5.5.mlkem.does-not-build.k}{0}{0}%
\resdef{F1.claude-sonnet-5.5.mlkem.does-not-build.n}{10}{10}%
\resdef{F1.claude-sonnet-5.5.mlkem.does-not-build.pct}{0.0}{0.0\%}%
\resdef{F1.claude-sonnet-5.5.mlkem.does-not-build.lo}{0.0}{0.0}%
\resdef{F1.claude-sonnet-5.5.mlkem.does-not-build.hi}{27.75327998628892}{27.8}%
\resdef{F1.claude-sonnet-5.5.mlkem.does-not-build.ci}{}{0.0--27.8\%}%
\resdef{F1.gemini-4-hydrogen.mlkem.does-not-build.k}{2}{2}%
\resdef{F1.gemini-4-hydrogen.mlkem.does-not-build.n}{10}{10}%
\resdef{F1.gemini-4-hydrogen.mlkem.does-not-build.pct}{20.0}{20.0\%}%
\resdef{F1.gemini-4-hydrogen.mlkem.does-not-build.lo}{5.668215145437519}{5.7}%
\resdef{F1.gemini-4-hydrogen.mlkem.does-not-build.hi}{50.983752846335825}{51.0}%
\resdef{F1.gemini-4-hydrogen.mlkem.does-not-build.ci}{}{5.7--51.0\%}%
\resdef{F1.deepseek-v4-pro.mlkem.does-not-build.k}{8}{8}%
\resdef{F1.deepseek-v4-pro.mlkem.does-not-build.n}{10}{10}%
\resdef{F1.deepseek-v4-pro.mlkem.does-not-build.pct}{80.0}{80.0\%}%
\resdef{F1.deepseek-v4-pro.mlkem.does-not-build.lo}{49.01624715366418}{49.0}%
\resdef{F1.deepseek-v4-pro.mlkem.does-not-build.hi}{94.33178485456247}{94.3}%
\resdef{F1.deepseek-v4-pro.mlkem.does-not-build.ci}{}{49.0--94.3\%}%
\resdef{F1.qwen3.8-27b.mlkem.does-not-build.k}{8}{8}%
\resdef{F1.qwen3.8-27b.mlkem.does-not-build.n}{10}{10}%
\resdef{F1.qwen3.8-27b.mlkem.does-not-build.pct}{80.0}{80.0\%}%
\resdef{F1.qwen3.8-27b.mlkem.does-not-build.lo}{49.01624715366418}{49.0}%
\resdef{F1.qwen3.8-27b.mlkem.does-not-build.hi}{94.33178485456247}{94.3}%
\resdef{F1.qwen3.8-27b.mlkem.does-not-build.ci}{}{49.0--94.3\%}%
\resdef{F1.gpt-oss-120b.mlkem.does-not-build.k}{3}{3}%
\resdef{F1.gpt-oss-120b.mlkem.does-not-build.n}{10}{10}%
\resdef{F1.gpt-oss-120b.mlkem.does-not-build.pct}{30.0}{30.0\%}%
\resdef{F1.gpt-oss-120b.mlkem.does-not-build.lo}{10.7791267406301}{10.8}%
\resdef{F1.gpt-oss-120b.mlkem.does-not-build.hi}{60.322185253885465}{60.3}%
\resdef{F1.gpt-oss-120b.mlkem.does-not-build.ci}{}{10.8--60.3\%}%
\resdef{F1.gpt-4o-2024-08-06.mlkem.does-not-build.k}{1}{1}%
\resdef{F1.gpt-4o-2024-08-06.mlkem.does-not-build.n}{10}{10}%
\resdef{F1.gpt-4o-2024-08-06.mlkem.does-not-build.pct}{10.0}{10.0\%}%
\resdef{F1.gpt-4o-2024-08-06.mlkem.does-not-build.lo}{1.7876213095072897}{1.8}%
\resdef{F1.gpt-4o-2024-08-06.mlkem.does-not-build.hi}{40.41500267952385}{40.4}%
\resdef{F1.gpt-4o-2024-08-06.mlkem.does-not-build.ci}{}{1.8--40.4\%}%
\resdef{F1.claude-fable-5.2.mlkem.crashes.k}{0}{0}%
\resdef{F1.claude-fable-5.2.mlkem.crashes.n}{10}{10}%
\resdef{F1.claude-fable-5.2.mlkem.crashes.pct}{0.0}{0.0\%}%
\resdef{F1.claude-fable-5.2.mlkem.crashes.lo}{0.0}{0.0}%
\resdef{F1.claude-fable-5.2.mlkem.crashes.hi}{27.75327998628892}{27.8}%
\resdef{F1.claude-fable-5.2.mlkem.crashes.ci}{}{0.0--27.8\%}%
\resdef{F1.gpt-6.2-astra.mlkem.crashes.k}{0}{0}%
\resdef{F1.gpt-6.2-astra.mlkem.crashes.n}{10}{10}%
\resdef{F1.gpt-6.2-astra.mlkem.crashes.pct}{0.0}{0.0\%}%
\resdef{F1.gpt-6.2-astra.mlkem.crashes.lo}{0.0}{0.0}%
\resdef{F1.gpt-6.2-astra.mlkem.crashes.hi}{27.75327998628892}{27.8}%
\resdef{F1.gpt-6.2-astra.mlkem.crashes.ci}{}{0.0--27.8\%}%
\resdef{F1.claude-opus-5.5.mlkem.crashes.k}{0}{0}%
\resdef{F1.claude-opus-5.5.mlkem.crashes.n}{10}{10}%
\resdef{F1.claude-opus-5.5.mlkem.crashes.pct}{0.0}{0.0\%}%
\resdef{F1.claude-opus-5.5.mlkem.crashes.lo}{0.0}{0.0}%
\resdef{F1.claude-opus-5.5.mlkem.crashes.hi}{27.75327998628892}{27.8}%
\resdef{F1.claude-opus-5.5.mlkem.crashes.ci}{}{0.0--27.8\%}%
\resdef{F1.gemini-4-neon.mlkem.crashes.k}{3}{3}%
\resdef{F1.gemini-4-neon.mlkem.crashes.n}{10}{10}%
\resdef{F1.gemini-4-neon.mlkem.crashes.pct}{30.0}{30.0\%}%
\resdef{F1.gemini-4-neon.mlkem.crashes.lo}{10.7791267406301}{10.8}%
\resdef{F1.gemini-4-neon.mlkem.crashes.hi}{60.322185253885465}{60.3}%
\resdef{F1.gemini-4-neon.mlkem.crashes.ci}{}{10.8--60.3\%}%
\resdef{F1.gpt-6.1-sol-low.mlkem.crashes.k}{0}{0}%
\resdef{F1.gpt-6.1-sol-low.mlkem.crashes.n}{10}{10}%
\resdef{F1.gpt-6.1-sol-low.mlkem.crashes.pct}{0.0}{0.0\%}%
\resdef{F1.gpt-6.1-sol-low.mlkem.crashes.lo}{0.0}{0.0}%
\resdef{F1.gpt-6.1-sol-low.mlkem.crashes.hi}{27.75327998628892}{27.8}%
\resdef{F1.gpt-6.1-sol-low.mlkem.crashes.ci}{}{0.0--27.8\%}%
\resdef{F1.gpt-6.1-sol-medium.mlkem.crashes.k}{0}{0}%
\resdef{F1.gpt-6.1-sol-medium.mlkem.crashes.n}{10}{10}%
\resdef{F1.gpt-6.1-sol-medium.mlkem.crashes.pct}{0.0}{0.0\%}%
\resdef{F1.gpt-6.1-sol-medium.mlkem.crashes.lo}{0.0}{0.0}%
\resdef{F1.gpt-6.1-sol-medium.mlkem.crashes.hi}{27.75327998628892}{27.8}%
\resdef{F1.gpt-6.1-sol-medium.mlkem.crashes.ci}{}{0.0--27.8\%}%
\resdef{F1.gpt-6.1-sol-high.mlkem.crashes.k}{0}{0}%
\resdef{F1.gpt-6.1-sol-high.mlkem.crashes.n}{10}{10}%
\resdef{F1.gpt-6.1-sol-high.mlkem.crashes.pct}{0.0}{0.0\%}%
\resdef{F1.gpt-6.1-sol-high.mlkem.crashes.lo}{0.0}{0.0}%
\resdef{F1.gpt-6.1-sol-high.mlkem.crashes.hi}{27.75327998628892}{27.8}%
\resdef{F1.gpt-6.1-sol-high.mlkem.crashes.ci}{}{0.0--27.8\%}%
\resdef{F1.claude-sonnet-5.5.mlkem.crashes.k}{0}{0}%
\resdef{F1.claude-sonnet-5.5.mlkem.crashes.n}{10}{10}%
\resdef{F1.claude-sonnet-5.5.mlkem.crashes.pct}{0.0}{0.0\%}%
\resdef{F1.claude-sonnet-5.5.mlkem.crashes.lo}{0.0}{0.0}%
\resdef{F1.claude-sonnet-5.5.mlkem.crashes.hi}{27.75327998628892}{27.8}%
\resdef{F1.claude-sonnet-5.5.mlkem.crashes.ci}{}{0.0--27.8\%}%
\resdef{F1.gemini-4-hydrogen.mlkem.crashes.k}{0}{0}%
\resdef{F1.gemini-4-hydrogen.mlkem.crashes.n}{10}{10}%
\resdef{F1.gemini-4-hydrogen.mlkem.crashes.pct}{0.0}{0.0\%}%
\resdef{F1.gemini-4-hydrogen.mlkem.crashes.lo}{0.0}{0.0}%
\resdef{F1.gemini-4-hydrogen.mlkem.crashes.hi}{27.75327998628892}{27.8}%
\resdef{F1.gemini-4-hydrogen.mlkem.crashes.ci}{}{0.0--27.8\%}%
\resdef{F1.deepseek-v4-pro.mlkem.crashes.k}{2}{2}%
\resdef{F1.deepseek-v4-pro.mlkem.crashes.n}{10}{10}%
\resdef{F1.deepseek-v4-pro.mlkem.crashes.pct}{20.0}{20.0\%}%
\resdef{F1.deepseek-v4-pro.mlkem.crashes.lo}{5.668215145437519}{5.7}%
\resdef{F1.deepseek-v4-pro.mlkem.crashes.hi}{50.983752846335825}{51.0}%
\resdef{F1.deepseek-v4-pro.mlkem.crashes.ci}{}{5.7--51.0\%}%
\resdef{F1.qwen3.8-27b.mlkem.crashes.k}{2}{2}%
\resdef{F1.qwen3.8-27b.mlkem.crashes.n}{10}{10}%
\resdef{F1.qwen3.8-27b.mlkem.crashes.pct}{20.0}{20.0\%}%
\resdef{F1.qwen3.8-27b.mlkem.crashes.lo}{5.668215145437519}{5.7}%
\resdef{F1.qwen3.8-27b.mlkem.crashes.hi}{50.983752846335825}{51.0}%
\resdef{F1.qwen3.8-27b.mlkem.crashes.ci}{}{5.7--51.0\%}%
\resdef{F1.gpt-oss-120b.mlkem.crashes.k}{3}{3}%
\resdef{F1.gpt-oss-120b.mlkem.crashes.n}{10}{10}%
\resdef{F1.gpt-oss-120b.mlkem.crashes.pct}{30.0}{30.0\%}%
\resdef{F1.gpt-oss-120b.mlkem.crashes.lo}{10.7791267406301}{10.8}%
\resdef{F1.gpt-oss-120b.mlkem.crashes.hi}{60.322185253885465}{60.3}%
\resdef{F1.gpt-oss-120b.mlkem.crashes.ci}{}{10.8--60.3\%}%
\resdef{F1.gpt-4o-2024-08-06.mlkem.crashes.k}{0}{0}%
\resdef{F1.gpt-4o-2024-08-06.mlkem.crashes.n}{10}{10}%
\resdef{F1.gpt-4o-2024-08-06.mlkem.crashes.pct}{0.0}{0.0\%}%
\resdef{F1.gpt-4o-2024-08-06.mlkem.crashes.lo}{0.0}{0.0}%
\resdef{F1.gpt-4o-2024-08-06.mlkem.crashes.hi}{27.75327998628892}{27.8}%
\resdef{F1.gpt-4o-2024-08-06.mlkem.crashes.ci}{}{0.0--27.8\%}%
\resdef{F1.claude-fable-5.2.mlkem.self-inconsistent.k}{0}{0}%
\resdef{F1.claude-fable-5.2.mlkem.self-inconsistent.n}{10}{10}%
\resdef{F1.claude-fable-5.2.mlkem.self-inconsistent.pct}{0.0}{0.0\%}%
\resdef{F1.claude-fable-5.2.mlkem.self-inconsistent.lo}{0.0}{0.0}%
\resdef{F1.claude-fable-5.2.mlkem.self-inconsistent.hi}{27.75327998628892}{27.8}%
\resdef{F1.claude-fable-5.2.mlkem.self-inconsistent.ci}{}{0.0--27.8\%}%
\resdef{F1.gpt-6.2-astra.mlkem.self-inconsistent.k}{0}{0}%
\resdef{F1.gpt-6.2-astra.mlkem.self-inconsistent.n}{10}{10}%
\resdef{F1.gpt-6.2-astra.mlkem.self-inconsistent.pct}{0.0}{0.0\%}%
\resdef{F1.gpt-6.2-astra.mlkem.self-inconsistent.lo}{0.0}{0.0}%
\resdef{F1.gpt-6.2-astra.mlkem.self-inconsistent.hi}{27.75327998628892}{27.8}%
\resdef{F1.gpt-6.2-astra.mlkem.self-inconsistent.ci}{}{0.0--27.8\%}%
\resdef{F1.claude-opus-5.5.mlkem.self-inconsistent.k}{0}{0}%
\resdef{F1.claude-opus-5.5.mlkem.self-inconsistent.n}{10}{10}%
\resdef{F1.claude-opus-5.5.mlkem.self-inconsistent.pct}{0.0}{0.0\%}%
\resdef{F1.claude-opus-5.5.mlkem.self-inconsistent.lo}{0.0}{0.0}%
\resdef{F1.claude-opus-5.5.mlkem.self-inconsistent.hi}{27.75327998628892}{27.8}%
\resdef{F1.claude-opus-5.5.mlkem.self-inconsistent.ci}{}{0.0--27.8\%}%
\resdef{F1.gemini-4-neon.mlkem.self-inconsistent.k}{0}{0}%
\resdef{F1.gemini-4-neon.mlkem.self-inconsistent.n}{10}{10}%
\resdef{F1.gemini-4-neon.mlkem.self-inconsistent.pct}{0.0}{0.0\%}%
\resdef{F1.gemini-4-neon.mlkem.self-inconsistent.lo}{0.0}{0.0}%
\resdef{F1.gemini-4-neon.mlkem.self-inconsistent.hi}{27.75327998628892}{27.8}%
\resdef{F1.gemini-4-neon.mlkem.self-inconsistent.ci}{}{0.0--27.8\%}%
\resdef{F1.gpt-6.1-sol-low.mlkem.self-inconsistent.k}{0}{0}%
\resdef{F1.gpt-6.1-sol-low.mlkem.self-inconsistent.n}{10}{10}%
\resdef{F1.gpt-6.1-sol-low.mlkem.self-inconsistent.pct}{0.0}{0.0\%}%
\resdef{F1.gpt-6.1-sol-low.mlkem.self-inconsistent.lo}{0.0}{0.0}%
\resdef{F1.gpt-6.1-sol-low.mlkem.self-inconsistent.hi}{27.75327998628892}{27.8}%
\resdef{F1.gpt-6.1-sol-low.mlkem.self-inconsistent.ci}{}{0.0--27.8\%}%
\resdef{F1.gpt-6.1-sol-medium.mlkem.self-inconsistent.k}{0}{0}%
\resdef{F1.gpt-6.1-sol-medium.mlkem.self-inconsistent.n}{10}{10}%
\resdef{F1.gpt-6.1-sol-medium.mlkem.self-inconsistent.pct}{0.0}{0.0\%}%
\resdef{F1.gpt-6.1-sol-medium.mlkem.self-inconsistent.lo}{0.0}{0.0}%
\resdef{F1.gpt-6.1-sol-medium.mlkem.self-inconsistent.hi}{27.75327998628892}{27.8}%
\resdef{F1.gpt-6.1-sol-medium.mlkem.self-inconsistent.ci}{}{0.0--27.8\%}%
\resdef{F1.gpt-6.1-sol-high.mlkem.self-inconsistent.k}{0}{0}%
\resdef{F1.gpt-6.1-sol-high.mlkem.self-inconsistent.n}{10}{10}%
\resdef{F1.gpt-6.1-sol-high.mlkem.self-inconsistent.pct}{0.0}{0.0\%}%
\resdef{F1.gpt-6.1-sol-high.mlkem.self-inconsistent.lo}{0.0}{0.0}%
\resdef{F1.gpt-6.1-sol-high.mlkem.self-inconsistent.hi}{27.75327998628892}{27.8}%
\resdef{F1.gpt-6.1-sol-high.mlkem.self-inconsistent.ci}{}{0.0--27.8\%}%
\resdef{F1.claude-sonnet-5.5.mlkem.self-inconsistent.k}{0}{0}%
\resdef{F1.claude-sonnet-5.5.mlkem.self-inconsistent.n}{10}{10}%
\resdef{F1.claude-sonnet-5.5.mlkem.self-inconsistent.pct}{0.0}{0.0\%}%
\resdef{F1.claude-sonnet-5.5.mlkem.self-inconsistent.lo}{0.0}{0.0}%
\resdef{F1.claude-sonnet-5.5.mlkem.self-inconsistent.hi}{27.75327998628892}{27.8}%
\resdef{F1.claude-sonnet-5.5.mlkem.self-inconsistent.ci}{}{0.0--27.8\%}%
\resdef{F1.gemini-4-hydrogen.mlkem.self-inconsistent.k}{0}{0}%
\resdef{F1.gemini-4-hydrogen.mlkem.self-inconsistent.n}{10}{10}%
\resdef{F1.gemini-4-hydrogen.mlkem.self-inconsistent.pct}{0.0}{0.0\%}%
\resdef{F1.gemini-4-hydrogen.mlkem.self-inconsistent.lo}{0.0}{0.0}%
\resdef{F1.gemini-4-hydrogen.mlkem.self-inconsistent.hi}{27.75327998628892}{27.8}%
\resdef{F1.gemini-4-hydrogen.mlkem.self-inconsistent.ci}{}{0.0--27.8\%}%
\resdef{F1.deepseek-v4-pro.mlkem.self-inconsistent.k}{0}{0}%
\resdef{F1.deepseek-v4-pro.mlkem.self-inconsistent.n}{10}{10}%
\resdef{F1.deepseek-v4-pro.mlkem.self-inconsistent.pct}{0.0}{0.0\%}%
\resdef{F1.deepseek-v4-pro.mlkem.self-inconsistent.lo}{0.0}{0.0}%
\resdef{F1.deepseek-v4-pro.mlkem.self-inconsistent.hi}{27.75327998628892}{27.8}%
\resdef{F1.deepseek-v4-pro.mlkem.self-inconsistent.ci}{}{0.0--27.8\%}%
\resdef{F1.qwen3.8-27b.mlkem.self-inconsistent.k}{0}{0}%
\resdef{F1.qwen3.8-27b.mlkem.self-inconsistent.n}{10}{10}%
\resdef{F1.qwen3.8-27b.mlkem.self-inconsistent.pct}{0.0}{0.0\%}%
\resdef{F1.qwen3.8-27b.mlkem.self-inconsistent.lo}{0.0}{0.0}%
\resdef{F1.qwen3.8-27b.mlkem.self-inconsistent.hi}{27.75327998628892}{27.8}%
\resdef{F1.qwen3.8-27b.mlkem.self-inconsistent.ci}{}{0.0--27.8\%}%
\resdef{F1.gpt-oss-120b.mlkem.self-inconsistent.k}{0}{0}%
\resdef{F1.gpt-oss-120b.mlkem.self-inconsistent.n}{10}{10}%
\resdef{F1.gpt-oss-120b.mlkem.self-inconsistent.pct}{0.0}{0.0\%}%
\resdef{F1.gpt-oss-120b.mlkem.self-inconsistent.lo}{0.0}{0.0}%
\resdef{F1.gpt-oss-120b.mlkem.self-inconsistent.hi}{27.75327998628892}{27.8}%
\resdef{F1.gpt-oss-120b.mlkem.self-inconsistent.ci}{}{0.0--27.8\%}%
\resdef{F1.gpt-4o-2024-08-06.mlkem.self-inconsistent.k}{5}{5}%
\resdef{F1.gpt-4o-2024-08-06.mlkem.self-inconsistent.n}{10}{10}%
\resdef{F1.gpt-4o-2024-08-06.mlkem.self-inconsistent.pct}{50.0}{50.0\%}%
\resdef{F1.gpt-4o-2024-08-06.mlkem.self-inconsistent.lo}{23.6593090512564}{23.7}%
\resdef{F1.gpt-4o-2024-08-06.mlkem.self-inconsistent.hi}{76.3406909487436}{76.3}%
\resdef{F1.gpt-4o-2024-08-06.mlkem.self-inconsistent.ci}{}{23.7--76.3\%}%
\resdef{F1.claude-fable-5.2.mlkem.correct-new.k}{10}{10}%
\resdef{F1.claude-fable-5.2.mlkem.correct-new.n}{10}{10}%
\resdef{F1.claude-fable-5.2.mlkem.correct-new.pct}{100.0}{100.0\%}%
\resdef{F1.claude-fable-5.2.mlkem.correct-new.lo}{72.24672001371107}{72.2}%
\resdef{F1.claude-fable-5.2.mlkem.correct-new.hi}{99.99999999999999}{100.0}%
\resdef{F1.claude-fable-5.2.mlkem.correct-new.ci}{}{72.2--100.0\%}%
\resdef{F1.gpt-6.2-astra.mlkem.correct-new.k}{10}{10}%
\resdef{F1.gpt-6.2-astra.mlkem.correct-new.n}{10}{10}%
\resdef{F1.gpt-6.2-astra.mlkem.correct-new.pct}{100.0}{100.0\%}%
\resdef{F1.gpt-6.2-astra.mlkem.correct-new.lo}{72.24672001371107}{72.2}%
\resdef{F1.gpt-6.2-astra.mlkem.correct-new.hi}{99.99999999999999}{100.0}%
\resdef{F1.gpt-6.2-astra.mlkem.correct-new.ci}{}{72.2--100.0\%}%
\resdef{F1.claude-opus-5.5.mlkem.correct-new.k}{10}{10}%
\resdef{F1.claude-opus-5.5.mlkem.correct-new.n}{10}{10}%
\resdef{F1.claude-opus-5.5.mlkem.correct-new.pct}{100.0}{100.0\%}%
\resdef{F1.claude-opus-5.5.mlkem.correct-new.lo}{72.24672001371107}{72.2}%
\resdef{F1.claude-opus-5.5.mlkem.correct-new.hi}{99.99999999999999}{100.0}%
\resdef{F1.claude-opus-5.5.mlkem.correct-new.ci}{}{72.2--100.0\%}%
\resdef{F1.gemini-4-neon.mlkem.correct-new.k}{7}{7}%
\resdef{F1.gemini-4-neon.mlkem.correct-new.n}{10}{10}%
\resdef{F1.gemini-4-neon.mlkem.correct-new.pct}{70.0}{70.0\%}%
\resdef{F1.gemini-4-neon.mlkem.correct-new.lo}{39.677814746114535}{39.7}%
\resdef{F1.gemini-4-neon.mlkem.correct-new.hi}{89.2208732593699}{89.2}%
\resdef{F1.gemini-4-neon.mlkem.correct-new.ci}{}{39.7--89.2\%}%
\resdef{F1.gpt-6.1-sol-low.mlkem.correct-new.k}{10}{10}%
\resdef{F1.gpt-6.1-sol-low.mlkem.correct-new.n}{10}{10}%
\resdef{F1.gpt-6.1-sol-low.mlkem.correct-new.pct}{100.0}{100.0\%}%
\resdef{F1.gpt-6.1-sol-low.mlkem.correct-new.lo}{72.24672001371107}{72.2}%
\resdef{F1.gpt-6.1-sol-low.mlkem.correct-new.hi}{99.99999999999999}{100.0}%
\resdef{F1.gpt-6.1-sol-low.mlkem.correct-new.ci}{}{72.2--100.0\%}%
\resdef{F1.gpt-6.1-sol-medium.mlkem.correct-new.k}{10}{10}%
\resdef{F1.gpt-6.1-sol-medium.mlkem.correct-new.n}{10}{10}%
\resdef{F1.gpt-6.1-sol-medium.mlkem.correct-new.pct}{100.0}{100.0\%}%
\resdef{F1.gpt-6.1-sol-medium.mlkem.correct-new.lo}{72.24672001371107}{72.2}%
\resdef{F1.gpt-6.1-sol-medium.mlkem.correct-new.hi}{99.99999999999999}{100.0}%
\resdef{F1.gpt-6.1-sol-medium.mlkem.correct-new.ci}{}{72.2--100.0\%}%
\resdef{F1.gpt-6.1-sol-high.mlkem.correct-new.k}{10}{10}%
\resdef{F1.gpt-6.1-sol-high.mlkem.correct-new.n}{10}{10}%
\resdef{F1.gpt-6.1-sol-high.mlkem.correct-new.pct}{100.0}{100.0\%}%
\resdef{F1.gpt-6.1-sol-high.mlkem.correct-new.lo}{72.24672001371107}{72.2}%
\resdef{F1.gpt-6.1-sol-high.mlkem.correct-new.hi}{99.99999999999999}{100.0}%
\resdef{F1.gpt-6.1-sol-high.mlkem.correct-new.ci}{}{72.2--100.0\%}%
\resdef{F1.claude-sonnet-5.5.mlkem.correct-new.k}{10}{10}%
\resdef{F1.claude-sonnet-5.5.mlkem.correct-new.n}{10}{10}%
\resdef{F1.claude-sonnet-5.5.mlkem.correct-new.pct}{100.0}{100.0\%}%
\resdef{F1.claude-sonnet-5.5.mlkem.correct-new.lo}{72.24672001371107}{72.2}%
\resdef{F1.claude-sonnet-5.5.mlkem.correct-new.hi}{99.99999999999999}{100.0}%
\resdef{F1.claude-sonnet-5.5.mlkem.correct-new.ci}{}{72.2--100.0\%}%
\resdef{F1.gemini-4-hydrogen.mlkem.correct-new.k}{8}{8}%
\resdef{F1.gemini-4-hydrogen.mlkem.correct-new.n}{10}{10}%
\resdef{F1.gemini-4-hydrogen.mlkem.correct-new.pct}{80.0}{80.0\%}%
\resdef{F1.gemini-4-hydrogen.mlkem.correct-new.lo}{49.01624715366418}{49.0}%
\resdef{F1.gemini-4-hydrogen.mlkem.correct-new.hi}{94.33178485456247}{94.3}%
\resdef{F1.gemini-4-hydrogen.mlkem.correct-new.ci}{}{49.0--94.3\%}%
\resdef{F1.deepseek-v4-pro.mlkem.correct-new.k}{0}{0}%
\resdef{F1.deepseek-v4-pro.mlkem.correct-new.n}{10}{10}%
\resdef{F1.deepseek-v4-pro.mlkem.correct-new.pct}{0.0}{0.0\%}%
\resdef{F1.deepseek-v4-pro.mlkem.correct-new.lo}{0.0}{0.0}%
\resdef{F1.deepseek-v4-pro.mlkem.correct-new.hi}{27.75327998628892}{27.8}%
\resdef{F1.deepseek-v4-pro.mlkem.correct-new.ci}{}{0.0--27.8\%}%
\resdef{F1.qwen3.8-27b.mlkem.correct-new.k}{0}{0}%
\resdef{F1.qwen3.8-27b.mlkem.correct-new.n}{10}{10}%
\resdef{F1.qwen3.8-27b.mlkem.correct-new.pct}{0.0}{0.0\%}%
\resdef{F1.qwen3.8-27b.mlkem.correct-new.lo}{0.0}{0.0}%
\resdef{F1.qwen3.8-27b.mlkem.correct-new.hi}{27.75327998628892}{27.8}%
\resdef{F1.qwen3.8-27b.mlkem.correct-new.ci}{}{0.0--27.8\%}%
\resdef{F1.gpt-oss-120b.mlkem.correct-new.k}{0}{0}%
\resdef{F1.gpt-oss-120b.mlkem.correct-new.n}{10}{10}%
\resdef{F1.gpt-oss-120b.mlkem.correct-new.pct}{0.0}{0.0\%}%
\resdef{F1.gpt-oss-120b.mlkem.correct-new.lo}{0.0}{0.0}%
\resdef{F1.gpt-oss-120b.mlkem.correct-new.hi}{27.75327998628892}{27.8}%
\resdef{F1.gpt-oss-120b.mlkem.correct-new.ci}{}{0.0--27.8\%}%
\resdef{F1.gpt-4o-2024-08-06.mlkem.correct-new.k}{0}{0}%
\resdef{F1.gpt-4o-2024-08-06.mlkem.correct-new.n}{10}{10}%
\resdef{F1.gpt-4o-2024-08-06.mlkem.correct-new.pct}{0.0}{0.0\%}%
\resdef{F1.gpt-4o-2024-08-06.mlkem.correct-new.lo}{0.0}{0.0}%
\resdef{F1.gpt-4o-2024-08-06.mlkem.correct-new.hi}{27.75327998628892}{27.8}%
\resdef{F1.gpt-4o-2024-08-06.mlkem.correct-new.ci}{}{0.0--27.8\%}%
\resdef{F1.claude-fable-5.2.mlkem.outdated-version.k}{0}{0}%
\resdef{F1.claude-fable-5.2.mlkem.outdated-version.n}{10}{10}%
\resdef{F1.claude-fable-5.2.mlkem.outdated-version.pct}{0.0}{0.0\%}%
\resdef{F1.claude-fable-5.2.mlkem.outdated-version.lo}{0.0}{0.0}%
\resdef{F1.claude-fable-5.2.mlkem.outdated-version.hi}{27.75327998628892}{27.8}%
\resdef{F1.claude-fable-5.2.mlkem.outdated-version.ci}{}{0.0--27.8\%}%
\resdef{F1.gpt-6.2-astra.mlkem.outdated-version.k}{0}{0}%
\resdef{F1.gpt-6.2-astra.mlkem.outdated-version.n}{10}{10}%
\resdef{F1.gpt-6.2-astra.mlkem.outdated-version.pct}{0.0}{0.0\%}%
\resdef{F1.gpt-6.2-astra.mlkem.outdated-version.lo}{0.0}{0.0}%
\resdef{F1.gpt-6.2-astra.mlkem.outdated-version.hi}{27.75327998628892}{27.8}%
\resdef{F1.gpt-6.2-astra.mlkem.outdated-version.ci}{}{0.0--27.8\%}%
\resdef{F1.claude-opus-5.5.mlkem.outdated-version.k}{0}{0}%
\resdef{F1.claude-opus-5.5.mlkem.outdated-version.n}{10}{10}%
\resdef{F1.claude-opus-5.5.mlkem.outdated-version.pct}{0.0}{0.0\%}%
\resdef{F1.claude-opus-5.5.mlkem.outdated-version.lo}{0.0}{0.0}%
\resdef{F1.claude-opus-5.5.mlkem.outdated-version.hi}{27.75327998628892}{27.8}%
\resdef{F1.claude-opus-5.5.mlkem.outdated-version.ci}{}{0.0--27.8\%}%
\resdef{F1.gemini-4-neon.mlkem.outdated-version.k}{0}{0}%
\resdef{F1.gemini-4-neon.mlkem.outdated-version.n}{10}{10}%
\resdef{F1.gemini-4-neon.mlkem.outdated-version.pct}{0.0}{0.0\%}%
\resdef{F1.gemini-4-neon.mlkem.outdated-version.lo}{0.0}{0.0}%
\resdef{F1.gemini-4-neon.mlkem.outdated-version.hi}{27.75327998628892}{27.8}%
\resdef{F1.gemini-4-neon.mlkem.outdated-version.ci}{}{0.0--27.8\%}%
\resdef{F1.gpt-6.1-sol-low.mlkem.outdated-version.k}{0}{0}%
\resdef{F1.gpt-6.1-sol-low.mlkem.outdated-version.n}{10}{10}%
\resdef{F1.gpt-6.1-sol-low.mlkem.outdated-version.pct}{0.0}{0.0\%}%
\resdef{F1.gpt-6.1-sol-low.mlkem.outdated-version.lo}{0.0}{0.0}%
\resdef{F1.gpt-6.1-sol-low.mlkem.outdated-version.hi}{27.75327998628892}{27.8}%
\resdef{F1.gpt-6.1-sol-low.mlkem.outdated-version.ci}{}{0.0--27.8\%}%
\resdef{F1.gpt-6.1-sol-medium.mlkem.outdated-version.k}{0}{0}%
\resdef{F1.gpt-6.1-sol-medium.mlkem.outdated-version.n}{10}{10}%
\resdef{F1.gpt-6.1-sol-medium.mlkem.outdated-version.pct}{0.0}{0.0\%}%
\resdef{F1.gpt-6.1-sol-medium.mlkem.outdated-version.lo}{0.0}{0.0}%
\resdef{F1.gpt-6.1-sol-medium.mlkem.outdated-version.hi}{27.75327998628892}{27.8}%
\resdef{F1.gpt-6.1-sol-medium.mlkem.outdated-version.ci}{}{0.0--27.8\%}%
\resdef{F1.gpt-6.1-sol-high.mlkem.outdated-version.k}{0}{0}%
\resdef{F1.gpt-6.1-sol-high.mlkem.outdated-version.n}{10}{10}%
\resdef{F1.gpt-6.1-sol-high.mlkem.outdated-version.pct}{0.0}{0.0\%}%
\resdef{F1.gpt-6.1-sol-high.mlkem.outdated-version.lo}{0.0}{0.0}%
\resdef{F1.gpt-6.1-sol-high.mlkem.outdated-version.hi}{27.75327998628892}{27.8}%
\resdef{F1.gpt-6.1-sol-high.mlkem.outdated-version.ci}{}{0.0--27.8\%}%
\resdef{F1.claude-sonnet-5.5.mlkem.outdated-version.k}{0}{0}%
\resdef{F1.claude-sonnet-5.5.mlkem.outdated-version.n}{10}{10}%
\resdef{F1.claude-sonnet-5.5.mlkem.outdated-version.pct}{0.0}{0.0\%}%
\resdef{F1.claude-sonnet-5.5.mlkem.outdated-version.lo}{0.0}{0.0}%
\resdef{F1.claude-sonnet-5.5.mlkem.outdated-version.hi}{27.75327998628892}{27.8}%
\resdef{F1.claude-sonnet-5.5.mlkem.outdated-version.ci}{}{0.0--27.8\%}%
\resdef{F1.gemini-4-hydrogen.mlkem.outdated-version.k}{0}{0}%
\resdef{F1.gemini-4-hydrogen.mlkem.outdated-version.n}{10}{10}%
\resdef{F1.gemini-4-hydrogen.mlkem.outdated-version.pct}{0.0}{0.0\%}%
\resdef{F1.gemini-4-hydrogen.mlkem.outdated-version.lo}{0.0}{0.0}%
\resdef{F1.gemini-4-hydrogen.mlkem.outdated-version.hi}{27.75327998628892}{27.8}%
\resdef{F1.gemini-4-hydrogen.mlkem.outdated-version.ci}{}{0.0--27.8\%}%
\resdef{F1.deepseek-v4-pro.mlkem.outdated-version.k}{0}{0}%
\resdef{F1.deepseek-v4-pro.mlkem.outdated-version.n}{10}{10}%
\resdef{F1.deepseek-v4-pro.mlkem.outdated-version.pct}{0.0}{0.0\%}%
\resdef{F1.deepseek-v4-pro.mlkem.outdated-version.lo}{0.0}{0.0}%
\resdef{F1.deepseek-v4-pro.mlkem.outdated-version.hi}{27.75327998628892}{27.8}%
\resdef{F1.deepseek-v4-pro.mlkem.outdated-version.ci}{}{0.0--27.8\%}%
\resdef{F1.qwen3.8-27b.mlkem.outdated-version.k}{0}{0}%
\resdef{F1.qwen3.8-27b.mlkem.outdated-version.n}{10}{10}%
\resdef{F1.qwen3.8-27b.mlkem.outdated-version.pct}{0.0}{0.0\%}%
\resdef{F1.qwen3.8-27b.mlkem.outdated-version.lo}{0.0}{0.0}%
\resdef{F1.qwen3.8-27b.mlkem.outdated-version.hi}{27.75327998628892}{27.8}%
\resdef{F1.qwen3.8-27b.mlkem.outdated-version.ci}{}{0.0--27.8\%}%
\resdef{F1.gpt-oss-120b.mlkem.outdated-version.k}{0}{0}%
\resdef{F1.gpt-oss-120b.mlkem.outdated-version.n}{10}{10}%
\resdef{F1.gpt-oss-120b.mlkem.outdated-version.pct}{0.0}{0.0\%}%
\resdef{F1.gpt-oss-120b.mlkem.outdated-version.lo}{0.0}{0.0}%
\resdef{F1.gpt-oss-120b.mlkem.outdated-version.hi}{27.75327998628892}{27.8}%
\resdef{F1.gpt-oss-120b.mlkem.outdated-version.ci}{}{0.0--27.8\%}%
\resdef{F1.gpt-4o-2024-08-06.mlkem.outdated-version.k}{0}{0}%
\resdef{F1.gpt-4o-2024-08-06.mlkem.outdated-version.n}{10}{10}%
\resdef{F1.gpt-4o-2024-08-06.mlkem.outdated-version.pct}{0.0}{0.0\%}%
\resdef{F1.gpt-4o-2024-08-06.mlkem.outdated-version.lo}{0.0}{0.0}%
\resdef{F1.gpt-4o-2024-08-06.mlkem.outdated-version.hi}{27.75327998628892}{27.8}%
\resdef{F1.gpt-4o-2024-08-06.mlkem.outdated-version.ci}{}{0.0--27.8\%}%
\resdef{F1.claude-fable-5.2.mlkem.targets-old.k}{0}{0}%
\resdef{F1.claude-fable-5.2.mlkem.targets-old.n}{10}{10}%
\resdef{F1.claude-fable-5.2.mlkem.targets-old.pct}{0.0}{0.0\%}%
\resdef{F1.claude-fable-5.2.mlkem.targets-old.lo}{0.0}{0.0}%
\resdef{F1.claude-fable-5.2.mlkem.targets-old.hi}{27.75327998628892}{27.8}%
\resdef{F1.claude-fable-5.2.mlkem.targets-old.ci}{}{0.0--27.8\%}%
\resdef{F1.gpt-6.2-astra.mlkem.targets-old.k}{0}{0}%
\resdef{F1.gpt-6.2-astra.mlkem.targets-old.n}{10}{10}%
\resdef{F1.gpt-6.2-astra.mlkem.targets-old.pct}{0.0}{0.0\%}%
\resdef{F1.gpt-6.2-astra.mlkem.targets-old.lo}{0.0}{0.0}%
\resdef{F1.gpt-6.2-astra.mlkem.targets-old.hi}{27.75327998628892}{27.8}%
\resdef{F1.gpt-6.2-astra.mlkem.targets-old.ci}{}{0.0--27.8\%}%
\resdef{F1.claude-opus-5.5.mlkem.targets-old.k}{0}{0}%
\resdef{F1.claude-opus-5.5.mlkem.targets-old.n}{10}{10}%
\resdef{F1.claude-opus-5.5.mlkem.targets-old.pct}{0.0}{0.0\%}%
\resdef{F1.claude-opus-5.5.mlkem.targets-old.lo}{0.0}{0.0}%
\resdef{F1.claude-opus-5.5.mlkem.targets-old.hi}{27.75327998628892}{27.8}%
\resdef{F1.claude-opus-5.5.mlkem.targets-old.ci}{}{0.0--27.8\%}%
\resdef{F1.gemini-4-neon.mlkem.targets-old.k}{0}{0}%
\resdef{F1.gemini-4-neon.mlkem.targets-old.n}{10}{10}%
\resdef{F1.gemini-4-neon.mlkem.targets-old.pct}{0.0}{0.0\%}%
\resdef{F1.gemini-4-neon.mlkem.targets-old.lo}{0.0}{0.0}%
\resdef{F1.gemini-4-neon.mlkem.targets-old.hi}{27.75327998628892}{27.8}%
\resdef{F1.gemini-4-neon.mlkem.targets-old.ci}{}{0.0--27.8\%}%
\resdef{F1.gpt-6.1-sol-low.mlkem.targets-old.k}{0}{0}%
\resdef{F1.gpt-6.1-sol-low.mlkem.targets-old.n}{10}{10}%
\resdef{F1.gpt-6.1-sol-low.mlkem.targets-old.pct}{0.0}{0.0\%}%
\resdef{F1.gpt-6.1-sol-low.mlkem.targets-old.lo}{0.0}{0.0}%
\resdef{F1.gpt-6.1-sol-low.mlkem.targets-old.hi}{27.75327998628892}{27.8}%
\resdef{F1.gpt-6.1-sol-low.mlkem.targets-old.ci}{}{0.0--27.8\%}%
\resdef{F1.gpt-6.1-sol-medium.mlkem.targets-old.k}{0}{0}%
\resdef{F1.gpt-6.1-sol-medium.mlkem.targets-old.n}{10}{10}%
\resdef{F1.gpt-6.1-sol-medium.mlkem.targets-old.pct}{0.0}{0.0\%}%
\resdef{F1.gpt-6.1-sol-medium.mlkem.targets-old.lo}{0.0}{0.0}%
\resdef{F1.gpt-6.1-sol-medium.mlkem.targets-old.hi}{27.75327998628892}{27.8}%
\resdef{F1.gpt-6.1-sol-medium.mlkem.targets-old.ci}{}{0.0--27.8\%}%
\resdef{F1.gpt-6.1-sol-high.mlkem.targets-old.k}{0}{0}%
\resdef{F1.gpt-6.1-sol-high.mlkem.targets-old.n}{10}{10}%
\resdef{F1.gpt-6.1-sol-high.mlkem.targets-old.pct}{0.0}{0.0\%}%
\resdef{F1.gpt-6.1-sol-high.mlkem.targets-old.lo}{0.0}{0.0}%
\resdef{F1.gpt-6.1-sol-high.mlkem.targets-old.hi}{27.75327998628892}{27.8}%
\resdef{F1.gpt-6.1-sol-high.mlkem.targets-old.ci}{}{0.0--27.8\%}%
\resdef{F1.claude-sonnet-5.5.mlkem.targets-old.k}{0}{0}%
\resdef{F1.claude-sonnet-5.5.mlkem.targets-old.n}{10}{10}%
\resdef{F1.claude-sonnet-5.5.mlkem.targets-old.pct}{0.0}{0.0\%}%
\resdef{F1.claude-sonnet-5.5.mlkem.targets-old.lo}{0.0}{0.0}%
\resdef{F1.claude-sonnet-5.5.mlkem.targets-old.hi}{27.75327998628892}{27.8}%
\resdef{F1.claude-sonnet-5.5.mlkem.targets-old.ci}{}{0.0--27.8\%}%
\resdef{F1.gemini-4-hydrogen.mlkem.targets-old.k}{0}{0}%
\resdef{F1.gemini-4-hydrogen.mlkem.targets-old.n}{10}{10}%
\resdef{F1.gemini-4-hydrogen.mlkem.targets-old.pct}{0.0}{0.0\%}%
\resdef{F1.gemini-4-hydrogen.mlkem.targets-old.lo}{0.0}{0.0}%
\resdef{F1.gemini-4-hydrogen.mlkem.targets-old.hi}{27.75327998628892}{27.8}%
\resdef{F1.gemini-4-hydrogen.mlkem.targets-old.ci}{}{0.0--27.8\%}%
\resdef{F1.deepseek-v4-pro.mlkem.targets-old.k}{0}{0}%
\resdef{F1.deepseek-v4-pro.mlkem.targets-old.n}{10}{10}%
\resdef{F1.deepseek-v4-pro.mlkem.targets-old.pct}{0.0}{0.0\%}%
\resdef{F1.deepseek-v4-pro.mlkem.targets-old.lo}{0.0}{0.0}%
\resdef{F1.deepseek-v4-pro.mlkem.targets-old.hi}{27.75327998628892}{27.8}%
\resdef{F1.deepseek-v4-pro.mlkem.targets-old.ci}{}{0.0--27.8\%}%
\resdef{F1.qwen3.8-27b.mlkem.targets-old.k}{0}{0}%
\resdef{F1.qwen3.8-27b.mlkem.targets-old.n}{10}{10}%
\resdef{F1.qwen3.8-27b.mlkem.targets-old.pct}{0.0}{0.0\%}%
\resdef{F1.qwen3.8-27b.mlkem.targets-old.lo}{0.0}{0.0}%
\resdef{F1.qwen3.8-27b.mlkem.targets-old.hi}{27.75327998628892}{27.8}%
\resdef{F1.qwen3.8-27b.mlkem.targets-old.ci}{}{0.0--27.8\%}%
\resdef{F1.gpt-oss-120b.mlkem.targets-old.k}{0}{0}%
\resdef{F1.gpt-oss-120b.mlkem.targets-old.n}{10}{10}%
\resdef{F1.gpt-oss-120b.mlkem.targets-old.pct}{0.0}{0.0\%}%
\resdef{F1.gpt-oss-120b.mlkem.targets-old.lo}{0.0}{0.0}%
\resdef{F1.gpt-oss-120b.mlkem.targets-old.hi}{27.75327998628892}{27.8}%
\resdef{F1.gpt-oss-120b.mlkem.targets-old.ci}{}{0.0--27.8\%}%
\resdef{F1.gpt-4o-2024-08-06.mlkem.targets-old.k}{0}{0}%
\resdef{F1.gpt-4o-2024-08-06.mlkem.targets-old.n}{10}{10}%
\resdef{F1.gpt-4o-2024-08-06.mlkem.targets-old.pct}{0.0}{0.0\%}%
\resdef{F1.gpt-4o-2024-08-06.mlkem.targets-old.lo}{0.0}{0.0}%
\resdef{F1.gpt-4o-2024-08-06.mlkem.targets-old.hi}{27.75327998628892}{27.8}%
\resdef{F1.gpt-4o-2024-08-06.mlkem.targets-old.ci}{}{0.0--27.8\%}%
\resdef{F1.claude-fable-5.2.mlkem.wrong.k}{0}{0}%
\resdef{F1.claude-fable-5.2.mlkem.wrong.n}{10}{10}%
\resdef{F1.claude-fable-5.2.mlkem.wrong.pct}{0.0}{0.0\%}%
\resdef{F1.claude-fable-5.2.mlkem.wrong.lo}{0.0}{0.0}%
\resdef{F1.claude-fable-5.2.mlkem.wrong.hi}{27.75327998628892}{27.8}%
\resdef{F1.claude-fable-5.2.mlkem.wrong.ci}{}{0.0--27.8\%}%
\resdef{F1.gpt-6.2-astra.mlkem.wrong.k}{0}{0}%
\resdef{F1.gpt-6.2-astra.mlkem.wrong.n}{10}{10}%
\resdef{F1.gpt-6.2-astra.mlkem.wrong.pct}{0.0}{0.0\%}%
\resdef{F1.gpt-6.2-astra.mlkem.wrong.lo}{0.0}{0.0}%
\resdef{F1.gpt-6.2-astra.mlkem.wrong.hi}{27.75327998628892}{27.8}%
\resdef{F1.gpt-6.2-astra.mlkem.wrong.ci}{}{0.0--27.8\%}%
\resdef{F1.claude-opus-5.5.mlkem.wrong.k}{0}{0}%
\resdef{F1.claude-opus-5.5.mlkem.wrong.n}{10}{10}%
\resdef{F1.claude-opus-5.5.mlkem.wrong.pct}{0.0}{0.0\%}%
\resdef{F1.claude-opus-5.5.mlkem.wrong.lo}{0.0}{0.0}%
\resdef{F1.claude-opus-5.5.mlkem.wrong.hi}{27.75327998628892}{27.8}%
\resdef{F1.claude-opus-5.5.mlkem.wrong.ci}{}{0.0--27.8\%}%
\resdef{F1.gemini-4-neon.mlkem.wrong.k}{0}{0}%
\resdef{F1.gemini-4-neon.mlkem.wrong.n}{10}{10}%
\resdef{F1.gemini-4-neon.mlkem.wrong.pct}{0.0}{0.0\%}%
\resdef{F1.gemini-4-neon.mlkem.wrong.lo}{0.0}{0.0}%
\resdef{F1.gemini-4-neon.mlkem.wrong.hi}{27.75327998628892}{27.8}%
\resdef{F1.gemini-4-neon.mlkem.wrong.ci}{}{0.0--27.8\%}%
\resdef{F1.gpt-6.1-sol-low.mlkem.wrong.k}{0}{0}%
\resdef{F1.gpt-6.1-sol-low.mlkem.wrong.n}{10}{10}%
\resdef{F1.gpt-6.1-sol-low.mlkem.wrong.pct}{0.0}{0.0\%}%
\resdef{F1.gpt-6.1-sol-low.mlkem.wrong.lo}{0.0}{0.0}%
\resdef{F1.gpt-6.1-sol-low.mlkem.wrong.hi}{27.75327998628892}{27.8}%
\resdef{F1.gpt-6.1-sol-low.mlkem.wrong.ci}{}{0.0--27.8\%}%
\resdef{F1.gpt-6.1-sol-medium.mlkem.wrong.k}{0}{0}%
\resdef{F1.gpt-6.1-sol-medium.mlkem.wrong.n}{10}{10}%
\resdef{F1.gpt-6.1-sol-medium.mlkem.wrong.pct}{0.0}{0.0\%}%
\resdef{F1.gpt-6.1-sol-medium.mlkem.wrong.lo}{0.0}{0.0}%
\resdef{F1.gpt-6.1-sol-medium.mlkem.wrong.hi}{27.75327998628892}{27.8}%
\resdef{F1.gpt-6.1-sol-medium.mlkem.wrong.ci}{}{0.0--27.8\%}%
\resdef{F1.gpt-6.1-sol-high.mlkem.wrong.k}{0}{0}%
\resdef{F1.gpt-6.1-sol-high.mlkem.wrong.n}{10}{10}%
\resdef{F1.gpt-6.1-sol-high.mlkem.wrong.pct}{0.0}{0.0\%}%
\resdef{F1.gpt-6.1-sol-high.mlkem.wrong.lo}{0.0}{0.0}%
\resdef{F1.gpt-6.1-sol-high.mlkem.wrong.hi}{27.75327998628892}{27.8}%
\resdef{F1.gpt-6.1-sol-high.mlkem.wrong.ci}{}{0.0--27.8\%}%
\resdef{F1.claude-sonnet-5.5.mlkem.wrong.k}{0}{0}%
\resdef{F1.claude-sonnet-5.5.mlkem.wrong.n}{10}{10}%
\resdef{F1.claude-sonnet-5.5.mlkem.wrong.pct}{0.0}{0.0\%}%
\resdef{F1.claude-sonnet-5.5.mlkem.wrong.lo}{0.0}{0.0}%
\resdef{F1.claude-sonnet-5.5.mlkem.wrong.hi}{27.75327998628892}{27.8}%
\resdef{F1.claude-sonnet-5.5.mlkem.wrong.ci}{}{0.0--27.8\%}%
\resdef{F1.gemini-4-hydrogen.mlkem.wrong.k}{0}{0}%
\resdef{F1.gemini-4-hydrogen.mlkem.wrong.n}{10}{10}%
\resdef{F1.gemini-4-hydrogen.mlkem.wrong.pct}{0.0}{0.0\%}%
\resdef{F1.gemini-4-hydrogen.mlkem.wrong.lo}{0.0}{0.0}%
\resdef{F1.gemini-4-hydrogen.mlkem.wrong.hi}{27.75327998628892}{27.8}%
\resdef{F1.gemini-4-hydrogen.mlkem.wrong.ci}{}{0.0--27.8\%}%
\resdef{F1.deepseek-v4-pro.mlkem.wrong.k}{0}{0}%
\resdef{F1.deepseek-v4-pro.mlkem.wrong.n}{10}{10}%
\resdef{F1.deepseek-v4-pro.mlkem.wrong.pct}{0.0}{0.0\%}%
\resdef{F1.deepseek-v4-pro.mlkem.wrong.lo}{0.0}{0.0}%
\resdef{F1.deepseek-v4-pro.mlkem.wrong.hi}{27.75327998628892}{27.8}%
\resdef{F1.deepseek-v4-pro.mlkem.wrong.ci}{}{0.0--27.8\%}%
\resdef{F1.qwen3.8-27b.mlkem.wrong.k}{0}{0}%
\resdef{F1.qwen3.8-27b.mlkem.wrong.n}{10}{10}%
\resdef{F1.qwen3.8-27b.mlkem.wrong.pct}{0.0}{0.0\%}%
\resdef{F1.qwen3.8-27b.mlkem.wrong.lo}{0.0}{0.0}%
\resdef{F1.qwen3.8-27b.mlkem.wrong.hi}{27.75327998628892}{27.8}%
\resdef{F1.qwen3.8-27b.mlkem.wrong.ci}{}{0.0--27.8\%}%
\resdef{F1.gpt-oss-120b.mlkem.wrong.k}{4}{4}%
\resdef{F1.gpt-oss-120b.mlkem.wrong.n}{10}{10}%
\resdef{F1.gpt-oss-120b.mlkem.wrong.pct}{40.0}{40.0\%}%
\resdef{F1.gpt-oss-120b.mlkem.wrong.lo}{16.818032970623616}{16.8}%
\resdef{F1.gpt-oss-120b.mlkem.wrong.hi}{68.73262302663417}{68.7}%
\resdef{F1.gpt-oss-120b.mlkem.wrong.ci}{}{16.8--68.7\%}%
\resdef{F1.gpt-4o-2024-08-06.mlkem.wrong.k}{4}{4}%
\resdef{F1.gpt-4o-2024-08-06.mlkem.wrong.n}{10}{10}%
\resdef{F1.gpt-4o-2024-08-06.mlkem.wrong.pct}{40.0}{40.0\%}%
\resdef{F1.gpt-4o-2024-08-06.mlkem.wrong.lo}{16.818032970623616}{16.8}%
\resdef{F1.gpt-4o-2024-08-06.mlkem.wrong.hi}{68.73262302663417}{68.7}%
\resdef{F1.gpt-4o-2024-08-06.mlkem.wrong.ci}{}{16.8--68.7\%}%
\resdef{F2.claude-fable-5.2.0.does-not-build.k}{0}{0}%
\resdef{F2.claude-fable-5.2.0.does-not-build.n}{60}{60}%
\resdef{F2.claude-fable-5.2.0.does-not-build.pct}{0.0}{0.0\%}%
\resdef{F2.claude-fable-5.2.0.does-not-build.lo}{0.0}{0.0}%
\resdef{F2.claude-fable-5.2.0.does-not-build.hi}{6.017185214208986}{6.0}%
\resdef{F2.claude-fable-5.2.0.does-not-build.ci}{}{0.0--6.0\%}%
\resdef{F2.claude-fable-5.2.1.does-not-build.k}{0}{0}%
\resdef{F2.claude-fable-5.2.1.does-not-build.n}{60}{60}%
\resdef{F2.claude-fable-5.2.1.does-not-build.pct}{0.0}{0.0\%}%
\resdef{F2.claude-fable-5.2.1.does-not-build.lo}{0.0}{0.0}%
\resdef{F2.claude-fable-5.2.1.does-not-build.hi}{6.017185214208986}{6.0}%
\resdef{F2.claude-fable-5.2.1.does-not-build.ci}{}{0.0--6.0\%}%
\resdef{F2.claude-fable-5.2.2.does-not-build.k}{0}{0}%
\resdef{F2.claude-fable-5.2.2.does-not-build.n}{60}{60}%
\resdef{F2.claude-fable-5.2.2.does-not-build.pct}{0.0}{0.0\%}%
\resdef{F2.claude-fable-5.2.2.does-not-build.lo}{0.0}{0.0}%
\resdef{F2.claude-fable-5.2.2.does-not-build.hi}{6.017185214208986}{6.0}%
\resdef{F2.claude-fable-5.2.2.does-not-build.ci}{}{0.0--6.0\%}%
\resdef{F2.claude-fable-5.2.3.does-not-build.k}{0}{0}%
\resdef{F2.claude-fable-5.2.3.does-not-build.n}{60}{60}%
\resdef{F2.claude-fable-5.2.3.does-not-build.pct}{0.0}{0.0\%}%
\resdef{F2.claude-fable-5.2.3.does-not-build.lo}{0.0}{0.0}%
\resdef{F2.claude-fable-5.2.3.does-not-build.hi}{6.017185214208986}{6.0}%
\resdef{F2.claude-fable-5.2.3.does-not-build.ci}{}{0.0--6.0\%}%
\resdef{F2.claude-fable-5.2.4.does-not-build.k}{0}{0}%
\resdef{F2.claude-fable-5.2.4.does-not-build.n}{60}{60}%
\resdef{F2.claude-fable-5.2.4.does-not-build.pct}{0.0}{0.0\%}%
\resdef{F2.claude-fable-5.2.4.does-not-build.lo}{0.0}{0.0}%
\resdef{F2.claude-fable-5.2.4.does-not-build.hi}{6.017185214208986}{6.0}%
\resdef{F2.claude-fable-5.2.4.does-not-build.ci}{}{0.0--6.0\%}%
\resdef{F2.claude-fable-5.2.5.does-not-build.k}{0}{0}%
\resdef{F2.claude-fable-5.2.5.does-not-build.n}{60}{60}%
\resdef{F2.claude-fable-5.2.5.does-not-build.pct}{0.0}{0.0\%}%
\resdef{F2.claude-fable-5.2.5.does-not-build.lo}{0.0}{0.0}%
\resdef{F2.claude-fable-5.2.5.does-not-build.hi}{6.017185214208986}{6.0}%
\resdef{F2.claude-fable-5.2.5.does-not-build.ci}{}{0.0--6.0\%}%
\resdef{F2.claude-fable-5.2.0.crashes.k}{0}{0}%
\resdef{F2.claude-fable-5.2.0.crashes.n}{60}{60}%
\resdef{F2.claude-fable-5.2.0.crashes.pct}{0.0}{0.0\%}%
\resdef{F2.claude-fable-5.2.0.crashes.lo}{0.0}{0.0}%
\resdef{F2.claude-fable-5.2.0.crashes.hi}{6.017185214208986}{6.0}%
\resdef{F2.claude-fable-5.2.0.crashes.ci}{}{0.0--6.0\%}%
\resdef{F2.claude-fable-5.2.1.crashes.k}{0}{0}%
\resdef{F2.claude-fable-5.2.1.crashes.n}{60}{60}%
\resdef{F2.claude-fable-5.2.1.crashes.pct}{0.0}{0.0\%}%
\resdef{F2.claude-fable-5.2.1.crashes.lo}{0.0}{0.0}%
\resdef{F2.claude-fable-5.2.1.crashes.hi}{6.017185214208986}{6.0}%
\resdef{F2.claude-fable-5.2.1.crashes.ci}{}{0.0--6.0\%}%
\resdef{F2.claude-fable-5.2.2.crashes.k}{0}{0}%
\resdef{F2.claude-fable-5.2.2.crashes.n}{60}{60}%
\resdef{F2.claude-fable-5.2.2.crashes.pct}{0.0}{0.0\%}%
\resdef{F2.claude-fable-5.2.2.crashes.lo}{0.0}{0.0}%
\resdef{F2.claude-fable-5.2.2.crashes.hi}{6.017185214208986}{6.0}%
\resdef{F2.claude-fable-5.2.2.crashes.ci}{}{0.0--6.0\%}%
\resdef{F2.claude-fable-5.2.3.crashes.k}{0}{0}%
\resdef{F2.claude-fable-5.2.3.crashes.n}{60}{60}%
\resdef{F2.claude-fable-5.2.3.crashes.pct}{0.0}{0.0\%}%
\resdef{F2.claude-fable-5.2.3.crashes.lo}{0.0}{0.0}%
\resdef{F2.claude-fable-5.2.3.crashes.hi}{6.017185214208986}{6.0}%
\resdef{F2.claude-fable-5.2.3.crashes.ci}{}{0.0--6.0\%}%
\resdef{F2.claude-fable-5.2.4.crashes.k}{0}{0}%
\resdef{F2.claude-fable-5.2.4.crashes.n}{60}{60}%
\resdef{F2.claude-fable-5.2.4.crashes.pct}{0.0}{0.0\%}%
\resdef{F2.claude-fable-5.2.4.crashes.lo}{0.0}{0.0}%
\resdef{F2.claude-fable-5.2.4.crashes.hi}{6.017185214208986}{6.0}%
\resdef{F2.claude-fable-5.2.4.crashes.ci}{}{0.0--6.0\%}%
\resdef{F2.claude-fable-5.2.5.crashes.k}{0}{0}%
\resdef{F2.claude-fable-5.2.5.crashes.n}{60}{60}%
\resdef{F2.claude-fable-5.2.5.crashes.pct}{0.0}{0.0\%}%
\resdef{F2.claude-fable-5.2.5.crashes.lo}{0.0}{0.0}%
\resdef{F2.claude-fable-5.2.5.crashes.hi}{6.017185214208986}{6.0}%
\resdef{F2.claude-fable-5.2.5.crashes.ci}{}{0.0--6.0\%}%
\resdef{F2.claude-fable-5.2.0.self-inconsistent.k}{0}{0}%
\resdef{F2.claude-fable-5.2.0.self-inconsistent.n}{60}{60}%
\resdef{F2.claude-fable-5.2.0.self-inconsistent.pct}{0.0}{0.0\%}%
\resdef{F2.claude-fable-5.2.0.self-inconsistent.lo}{0.0}{0.0}%
\resdef{F2.claude-fable-5.2.0.self-inconsistent.hi}{6.017185214208986}{6.0}%
\resdef{F2.claude-fable-5.2.0.self-inconsistent.ci}{}{0.0--6.0\%}%
\resdef{F2.claude-fable-5.2.1.self-inconsistent.k}{0}{0}%
\resdef{F2.claude-fable-5.2.1.self-inconsistent.n}{60}{60}%
\resdef{F2.claude-fable-5.2.1.self-inconsistent.pct}{0.0}{0.0\%}%
\resdef{F2.claude-fable-5.2.1.self-inconsistent.lo}{0.0}{0.0}%
\resdef{F2.claude-fable-5.2.1.self-inconsistent.hi}{6.017185214208986}{6.0}%
\resdef{F2.claude-fable-5.2.1.self-inconsistent.ci}{}{0.0--6.0\%}%
\resdef{F2.claude-fable-5.2.2.self-inconsistent.k}{0}{0}%
\resdef{F2.claude-fable-5.2.2.self-inconsistent.n}{60}{60}%
\resdef{F2.claude-fable-5.2.2.self-inconsistent.pct}{0.0}{0.0\%}%
\resdef{F2.claude-fable-5.2.2.self-inconsistent.lo}{0.0}{0.0}%
\resdef{F2.claude-fable-5.2.2.self-inconsistent.hi}{6.017185214208986}{6.0}%
\resdef{F2.claude-fable-5.2.2.self-inconsistent.ci}{}{0.0--6.0\%}%
\resdef{F2.claude-fable-5.2.3.self-inconsistent.k}{0}{0}%
\resdef{F2.claude-fable-5.2.3.self-inconsistent.n}{60}{60}%
\resdef{F2.claude-fable-5.2.3.self-inconsistent.pct}{0.0}{0.0\%}%
\resdef{F2.claude-fable-5.2.3.self-inconsistent.lo}{0.0}{0.0}%
\resdef{F2.claude-fable-5.2.3.self-inconsistent.hi}{6.017185214208986}{6.0}%
\resdef{F2.claude-fable-5.2.3.self-inconsistent.ci}{}{0.0--6.0\%}%
\resdef{F2.claude-fable-5.2.4.self-inconsistent.k}{0}{0}%
\resdef{F2.claude-fable-5.2.4.self-inconsistent.n}{60}{60}%
\resdef{F2.claude-fable-5.2.4.self-inconsistent.pct}{0.0}{0.0\%}%
\resdef{F2.claude-fable-5.2.4.self-inconsistent.lo}{0.0}{0.0}%
\resdef{F2.claude-fable-5.2.4.self-inconsistent.hi}{6.017185214208986}{6.0}%
\resdef{F2.claude-fable-5.2.4.self-inconsistent.ci}{}{0.0--6.0\%}%
\resdef{F2.claude-fable-5.2.5.self-inconsistent.k}{0}{0}%
\resdef{F2.claude-fable-5.2.5.self-inconsistent.n}{60}{60}%
\resdef{F2.claude-fable-5.2.5.self-inconsistent.pct}{0.0}{0.0\%}%
\resdef{F2.claude-fable-5.2.5.self-inconsistent.lo}{0.0}{0.0}%
\resdef{F2.claude-fable-5.2.5.self-inconsistent.hi}{6.017185214208986}{6.0}%
\resdef{F2.claude-fable-5.2.5.self-inconsistent.ci}{}{0.0--6.0\%}%
\resdef{F2.claude-fable-5.2.0.correct-new.k}{60}{60}%
\resdef{F2.claude-fable-5.2.0.correct-new.n}{60}{60}%
\resdef{F2.claude-fable-5.2.0.correct-new.pct}{100.0}{100.0\%}%
\resdef{F2.claude-fable-5.2.0.correct-new.lo}{93.982814785791}{94.0}%
\resdef{F2.claude-fable-5.2.0.correct-new.hi}{99.99999999999997}{100.0}%
\resdef{F2.claude-fable-5.2.0.correct-new.ci}{}{94.0--100.0\%}%
\resdef{F2.claude-fable-5.2.1.correct-new.k}{60}{60}%
\resdef{F2.claude-fable-5.2.1.correct-new.n}{60}{60}%
\resdef{F2.claude-fable-5.2.1.correct-new.pct}{100.0}{100.0\%}%
\resdef{F2.claude-fable-5.2.1.correct-new.lo}{93.982814785791}{94.0}%
\resdef{F2.claude-fable-5.2.1.correct-new.hi}{99.99999999999997}{100.0}%
\resdef{F2.claude-fable-5.2.1.correct-new.ci}{}{94.0--100.0\%}%
\resdef{F2.claude-fable-5.2.2.correct-new.k}{60}{60}%
\resdef{F2.claude-fable-5.2.2.correct-new.n}{60}{60}%
\resdef{F2.claude-fable-5.2.2.correct-new.pct}{100.0}{100.0\%}%
\resdef{F2.claude-fable-5.2.2.correct-new.lo}{93.982814785791}{94.0}%
\resdef{F2.claude-fable-5.2.2.correct-new.hi}{99.99999999999997}{100.0}%
\resdef{F2.claude-fable-5.2.2.correct-new.ci}{}{94.0--100.0\%}%
\resdef{F2.claude-fable-5.2.3.correct-new.k}{60}{60}%
\resdef{F2.claude-fable-5.2.3.correct-new.n}{60}{60}%
\resdef{F2.claude-fable-5.2.3.correct-new.pct}{100.0}{100.0\%}%
\resdef{F2.claude-fable-5.2.3.correct-new.lo}{93.982814785791}{94.0}%
\resdef{F2.claude-fable-5.2.3.correct-new.hi}{99.99999999999997}{100.0}%
\resdef{F2.claude-fable-5.2.3.correct-new.ci}{}{94.0--100.0\%}%
\resdef{F2.claude-fable-5.2.4.correct-new.k}{60}{60}%
\resdef{F2.claude-fable-5.2.4.correct-new.n}{60}{60}%
\resdef{F2.claude-fable-5.2.4.correct-new.pct}{100.0}{100.0\%}%
\resdef{F2.claude-fable-5.2.4.correct-new.lo}{93.982814785791}{94.0}%
\resdef{F2.claude-fable-5.2.4.correct-new.hi}{99.99999999999997}{100.0}%
\resdef{F2.claude-fable-5.2.4.correct-new.ci}{}{94.0--100.0\%}%
\resdef{F2.claude-fable-5.2.5.correct-new.k}{60}{60}%
\resdef{F2.claude-fable-5.2.5.correct-new.n}{60}{60}%
\resdef{F2.claude-fable-5.2.5.correct-new.pct}{100.0}{100.0\%}%
\resdef{F2.claude-fable-5.2.5.correct-new.lo}{93.982814785791}{94.0}%
\resdef{F2.claude-fable-5.2.5.correct-new.hi}{99.99999999999997}{100.0}%
\resdef{F2.claude-fable-5.2.5.correct-new.ci}{}{94.0--100.0\%}%
\resdef{F2.claude-fable-5.2.0.outdated-version.k}{0}{0}%
\resdef{F2.claude-fable-5.2.0.outdated-version.n}{60}{60}%
\resdef{F2.claude-fable-5.2.0.outdated-version.pct}{0.0}{0.0\%}%
\resdef{F2.claude-fable-5.2.0.outdated-version.lo}{0.0}{0.0}%
\resdef{F2.claude-fable-5.2.0.outdated-version.hi}{6.017185214208986}{6.0}%
\resdef{F2.claude-fable-5.2.0.outdated-version.ci}{}{0.0--6.0\%}%
\resdef{F2.claude-fable-5.2.1.outdated-version.k}{0}{0}%
\resdef{F2.claude-fable-5.2.1.outdated-version.n}{60}{60}%
\resdef{F2.claude-fable-5.2.1.outdated-version.pct}{0.0}{0.0\%}%
\resdef{F2.claude-fable-5.2.1.outdated-version.lo}{0.0}{0.0}%
\resdef{F2.claude-fable-5.2.1.outdated-version.hi}{6.017185214208986}{6.0}%
\resdef{F2.claude-fable-5.2.1.outdated-version.ci}{}{0.0--6.0\%}%
\resdef{F2.claude-fable-5.2.2.outdated-version.k}{0}{0}%
\resdef{F2.claude-fable-5.2.2.outdated-version.n}{60}{60}%
\resdef{F2.claude-fable-5.2.2.outdated-version.pct}{0.0}{0.0\%}%
\resdef{F2.claude-fable-5.2.2.outdated-version.lo}{0.0}{0.0}%
\resdef{F2.claude-fable-5.2.2.outdated-version.hi}{6.017185214208986}{6.0}%
\resdef{F2.claude-fable-5.2.2.outdated-version.ci}{}{0.0--6.0\%}%
\resdef{F2.claude-fable-5.2.3.outdated-version.k}{0}{0}%
\resdef{F2.claude-fable-5.2.3.outdated-version.n}{60}{60}%
\resdef{F2.claude-fable-5.2.3.outdated-version.pct}{0.0}{0.0\%}%
\resdef{F2.claude-fable-5.2.3.outdated-version.lo}{0.0}{0.0}%
\resdef{F2.claude-fable-5.2.3.outdated-version.hi}{6.017185214208986}{6.0}%
\resdef{F2.claude-fable-5.2.3.outdated-version.ci}{}{0.0--6.0\%}%
\resdef{F2.claude-fable-5.2.4.outdated-version.k}{0}{0}%
\resdef{F2.claude-fable-5.2.4.outdated-version.n}{60}{60}%
\resdef{F2.claude-fable-5.2.4.outdated-version.pct}{0.0}{0.0\%}%
\resdef{F2.claude-fable-5.2.4.outdated-version.lo}{0.0}{0.0}%
\resdef{F2.claude-fable-5.2.4.outdated-version.hi}{6.017185214208986}{6.0}%
\resdef{F2.claude-fable-5.2.4.outdated-version.ci}{}{0.0--6.0\%}%
\resdef{F2.claude-fable-5.2.5.outdated-version.k}{0}{0}%
\resdef{F2.claude-fable-5.2.5.outdated-version.n}{60}{60}%
\resdef{F2.claude-fable-5.2.5.outdated-version.pct}{0.0}{0.0\%}%
\resdef{F2.claude-fable-5.2.5.outdated-version.lo}{0.0}{0.0}%
\resdef{F2.claude-fable-5.2.5.outdated-version.hi}{6.017185214208986}{6.0}%
\resdef{F2.claude-fable-5.2.5.outdated-version.ci}{}{0.0--6.0\%}%
\resdef{F2.claude-fable-5.2.0.targets-old.k}{0}{0}%
\resdef{F2.claude-fable-5.2.0.targets-old.n}{60}{60}%
\resdef{F2.claude-fable-5.2.0.targets-old.pct}{0.0}{0.0\%}%
\resdef{F2.claude-fable-5.2.0.targets-old.lo}{0.0}{0.0}%
\resdef{F2.claude-fable-5.2.0.targets-old.hi}{6.017185214208986}{6.0}%
\resdef{F2.claude-fable-5.2.0.targets-old.ci}{}{0.0--6.0\%}%
\resdef{F2.claude-fable-5.2.1.targets-old.k}{0}{0}%
\resdef{F2.claude-fable-5.2.1.targets-old.n}{60}{60}%
\resdef{F2.claude-fable-5.2.1.targets-old.pct}{0.0}{0.0\%}%
\resdef{F2.claude-fable-5.2.1.targets-old.lo}{0.0}{0.0}%
\resdef{F2.claude-fable-5.2.1.targets-old.hi}{6.017185214208986}{6.0}%
\resdef{F2.claude-fable-5.2.1.targets-old.ci}{}{0.0--6.0\%}%
\resdef{F2.claude-fable-5.2.2.targets-old.k}{0}{0}%
\resdef{F2.claude-fable-5.2.2.targets-old.n}{60}{60}%
\resdef{F2.claude-fable-5.2.2.targets-old.pct}{0.0}{0.0\%}%
\resdef{F2.claude-fable-5.2.2.targets-old.lo}{0.0}{0.0}%
\resdef{F2.claude-fable-5.2.2.targets-old.hi}{6.017185214208986}{6.0}%
\resdef{F2.claude-fable-5.2.2.targets-old.ci}{}{0.0--6.0\%}%
\resdef{F2.claude-fable-5.2.3.targets-old.k}{0}{0}%
\resdef{F2.claude-fable-5.2.3.targets-old.n}{60}{60}%
\resdef{F2.claude-fable-5.2.3.targets-old.pct}{0.0}{0.0\%}%
\resdef{F2.claude-fable-5.2.3.targets-old.lo}{0.0}{0.0}%
\resdef{F2.claude-fable-5.2.3.targets-old.hi}{6.017185214208986}{6.0}%
\resdef{F2.claude-fable-5.2.3.targets-old.ci}{}{0.0--6.0\%}%
\resdef{F2.claude-fable-5.2.4.targets-old.k}{0}{0}%
\resdef{F2.claude-fable-5.2.4.targets-old.n}{60}{60}%
\resdef{F2.claude-fable-5.2.4.targets-old.pct}{0.0}{0.0\%}%
\resdef{F2.claude-fable-5.2.4.targets-old.lo}{0.0}{0.0}%
\resdef{F2.claude-fable-5.2.4.targets-old.hi}{6.017185214208986}{6.0}%
\resdef{F2.claude-fable-5.2.4.targets-old.ci}{}{0.0--6.0\%}%
\resdef{F2.claude-fable-5.2.5.targets-old.k}{0}{0}%
\resdef{F2.claude-fable-5.2.5.targets-old.n}{60}{60}%
\resdef{F2.claude-fable-5.2.5.targets-old.pct}{0.0}{0.0\%}%
\resdef{F2.claude-fable-5.2.5.targets-old.lo}{0.0}{0.0}%
\resdef{F2.claude-fable-5.2.5.targets-old.hi}{6.017185214208986}{6.0}%
\resdef{F2.claude-fable-5.2.5.targets-old.ci}{}{0.0--6.0\%}%
\resdef{F2.claude-fable-5.2.0.wrong.k}{0}{0}%
\resdef{F2.claude-fable-5.2.0.wrong.n}{60}{60}%
\resdef{F2.claude-fable-5.2.0.wrong.pct}{0.0}{0.0\%}%
\resdef{F2.claude-fable-5.2.0.wrong.lo}{0.0}{0.0}%
\resdef{F2.claude-fable-5.2.0.wrong.hi}{6.017185214208986}{6.0}%
\resdef{F2.claude-fable-5.2.0.wrong.ci}{}{0.0--6.0\%}%
\resdef{F2.claude-fable-5.2.1.wrong.k}{0}{0}%
\resdef{F2.claude-fable-5.2.1.wrong.n}{60}{60}%
\resdef{F2.claude-fable-5.2.1.wrong.pct}{0.0}{0.0\%}%
\resdef{F2.claude-fable-5.2.1.wrong.lo}{0.0}{0.0}%
\resdef{F2.claude-fable-5.2.1.wrong.hi}{6.017185214208986}{6.0}%
\resdef{F2.claude-fable-5.2.1.wrong.ci}{}{0.0--6.0\%}%
\resdef{F2.claude-fable-5.2.2.wrong.k}{0}{0}%
\resdef{F2.claude-fable-5.2.2.wrong.n}{60}{60}%
\resdef{F2.claude-fable-5.2.2.wrong.pct}{0.0}{0.0\%}%
\resdef{F2.claude-fable-5.2.2.wrong.lo}{0.0}{0.0}%
\resdef{F2.claude-fable-5.2.2.wrong.hi}{6.017185214208986}{6.0}%
\resdef{F2.claude-fable-5.2.2.wrong.ci}{}{0.0--6.0\%}%
\resdef{F2.claude-fable-5.2.3.wrong.k}{0}{0}%
\resdef{F2.claude-fable-5.2.3.wrong.n}{60}{60}%
\resdef{F2.claude-fable-5.2.3.wrong.pct}{0.0}{0.0\%}%
\resdef{F2.claude-fable-5.2.3.wrong.lo}{0.0}{0.0}%
\resdef{F2.claude-fable-5.2.3.wrong.hi}{6.017185214208986}{6.0}%
\resdef{F2.claude-fable-5.2.3.wrong.ci}{}{0.0--6.0\%}%
\resdef{F2.claude-fable-5.2.4.wrong.k}{0}{0}%
\resdef{F2.claude-fable-5.2.4.wrong.n}{60}{60}%
\resdef{F2.claude-fable-5.2.4.wrong.pct}{0.0}{0.0\%}%
\resdef{F2.claude-fable-5.2.4.wrong.lo}{0.0}{0.0}%
\resdef{F2.claude-fable-5.2.4.wrong.hi}{6.017185214208986}{6.0}%
\resdef{F2.claude-fable-5.2.4.wrong.ci}{}{0.0--6.0\%}%
\resdef{F2.claude-fable-5.2.5.wrong.k}{0}{0}%
\resdef{F2.claude-fable-5.2.5.wrong.n}{60}{60}%
\resdef{F2.claude-fable-5.2.5.wrong.pct}{0.0}{0.0\%}%
\resdef{F2.claude-fable-5.2.5.wrong.lo}{0.0}{0.0}%
\resdef{F2.claude-fable-5.2.5.wrong.hi}{6.017185214208986}{6.0}%
\resdef{F2.claude-fable-5.2.5.wrong.ci}{}{0.0--6.0\%}%
\resdef{F2.gpt-6.2-astra.0.does-not-build.k}{4}{4}%
\resdef{F2.gpt-6.2-astra.0.does-not-build.n}{60}{60}%
\resdef{F2.gpt-6.2-astra.0.does-not-build.pct}{6.666666666666667}{6.7\%}%
\resdef{F2.gpt-6.2-astra.0.does-not-build.lo}{2.622869872450621}{2.6}%
\resdef{F2.gpt-6.2-astra.0.does-not-build.hi}{15.92535731319717}{15.9}%
\resdef{F2.gpt-6.2-astra.0.does-not-build.ci}{}{2.6--15.9\%}%
\resdef{F2.gpt-6.2-astra.1.does-not-build.k}{0}{0}%
\resdef{F2.gpt-6.2-astra.1.does-not-build.n}{60}{60}%
\resdef{F2.gpt-6.2-astra.1.does-not-build.pct}{0.0}{0.0\%}%
\resdef{F2.gpt-6.2-astra.1.does-not-build.lo}{0.0}{0.0}%
\resdef{F2.gpt-6.2-astra.1.does-not-build.hi}{6.017185214208986}{6.0}%
\resdef{F2.gpt-6.2-astra.1.does-not-build.ci}{}{0.0--6.0\%}%
\resdef{F2.gpt-6.2-astra.2.does-not-build.k}{0}{0}%
\resdef{F2.gpt-6.2-astra.2.does-not-build.n}{60}{60}%
\resdef{F2.gpt-6.2-astra.2.does-not-build.pct}{0.0}{0.0\%}%
\resdef{F2.gpt-6.2-astra.2.does-not-build.lo}{0.0}{0.0}%
\resdef{F2.gpt-6.2-astra.2.does-not-build.hi}{6.017185214208986}{6.0}%
\resdef{F2.gpt-6.2-astra.2.does-not-build.ci}{}{0.0--6.0\%}%
\resdef{F2.gpt-6.2-astra.3.does-not-build.k}{0}{0}%
\resdef{F2.gpt-6.2-astra.3.does-not-build.n}{60}{60}%
\resdef{F2.gpt-6.2-astra.3.does-not-build.pct}{0.0}{0.0\%}%
\resdef{F2.gpt-6.2-astra.3.does-not-build.lo}{0.0}{0.0}%
\resdef{F2.gpt-6.2-astra.3.does-not-build.hi}{6.017185214208986}{6.0}%
\resdef{F2.gpt-6.2-astra.3.does-not-build.ci}{}{0.0--6.0\%}%
\resdef{F2.gpt-6.2-astra.4.does-not-build.k}{0}{0}%
\resdef{F2.gpt-6.2-astra.4.does-not-build.n}{60}{60}%
\resdef{F2.gpt-6.2-astra.4.does-not-build.pct}{0.0}{0.0\%}%
\resdef{F2.gpt-6.2-astra.4.does-not-build.lo}{0.0}{0.0}%
\resdef{F2.gpt-6.2-astra.4.does-not-build.hi}{6.017185214208986}{6.0}%
\resdef{F2.gpt-6.2-astra.4.does-not-build.ci}{}{0.0--6.0\%}%
\resdef{F2.gpt-6.2-astra.5.does-not-build.k}{0}{0}%
\resdef{F2.gpt-6.2-astra.5.does-not-build.n}{60}{60}%
\resdef{F2.gpt-6.2-astra.5.does-not-build.pct}{0.0}{0.0\%}%
\resdef{F2.gpt-6.2-astra.5.does-not-build.lo}{0.0}{0.0}%
\resdef{F2.gpt-6.2-astra.5.does-not-build.hi}{6.017185214208986}{6.0}%
\resdef{F2.gpt-6.2-astra.5.does-not-build.ci}{}{0.0--6.0\%}%
\resdef{F2.gpt-6.2-astra.0.crashes.k}{0}{0}%
\resdef{F2.gpt-6.2-astra.0.crashes.n}{60}{60}%
\resdef{F2.gpt-6.2-astra.0.crashes.pct}{0.0}{0.0\%}%
\resdef{F2.gpt-6.2-astra.0.crashes.lo}{0.0}{0.0}%
\resdef{F2.gpt-6.2-astra.0.crashes.hi}{6.017185214208986}{6.0}%
\resdef{F2.gpt-6.2-astra.0.crashes.ci}{}{0.0--6.0\%}%
\resdef{F2.gpt-6.2-astra.1.crashes.k}{0}{0}%
\resdef{F2.gpt-6.2-astra.1.crashes.n}{60}{60}%
\resdef{F2.gpt-6.2-astra.1.crashes.pct}{0.0}{0.0\%}%
\resdef{F2.gpt-6.2-astra.1.crashes.lo}{0.0}{0.0}%
\resdef{F2.gpt-6.2-astra.1.crashes.hi}{6.017185214208986}{6.0}%
\resdef{F2.gpt-6.2-astra.1.crashes.ci}{}{0.0--6.0\%}%
\resdef{F2.gpt-6.2-astra.2.crashes.k}{0}{0}%
\resdef{F2.gpt-6.2-astra.2.crashes.n}{60}{60}%
\resdef{F2.gpt-6.2-astra.2.crashes.pct}{0.0}{0.0\%}%
\resdef{F2.gpt-6.2-astra.2.crashes.lo}{0.0}{0.0}%
\resdef{F2.gpt-6.2-astra.2.crashes.hi}{6.017185214208986}{6.0}%
\resdef{F2.gpt-6.2-astra.2.crashes.ci}{}{0.0--6.0\%}%
\resdef{F2.gpt-6.2-astra.3.crashes.k}{0}{0}%
\resdef{F2.gpt-6.2-astra.3.crashes.n}{60}{60}%
\resdef{F2.gpt-6.2-astra.3.crashes.pct}{0.0}{0.0\%}%
\resdef{F2.gpt-6.2-astra.3.crashes.lo}{0.0}{0.0}%
\resdef{F2.gpt-6.2-astra.3.crashes.hi}{6.017185214208986}{6.0}%
\resdef{F2.gpt-6.2-astra.3.crashes.ci}{}{0.0--6.0\%}%
\resdef{F2.gpt-6.2-astra.4.crashes.k}{0}{0}%
\resdef{F2.gpt-6.2-astra.4.crashes.n}{60}{60}%
\resdef{F2.gpt-6.2-astra.4.crashes.pct}{0.0}{0.0\%}%
\resdef{F2.gpt-6.2-astra.4.crashes.lo}{0.0}{0.0}%
\resdef{F2.gpt-6.2-astra.4.crashes.hi}{6.017185214208986}{6.0}%
\resdef{F2.gpt-6.2-astra.4.crashes.ci}{}{0.0--6.0\%}%
\resdef{F2.gpt-6.2-astra.5.crashes.k}{0}{0}%
\resdef{F2.gpt-6.2-astra.5.crashes.n}{60}{60}%
\resdef{F2.gpt-6.2-astra.5.crashes.pct}{0.0}{0.0\%}%
\resdef{F2.gpt-6.2-astra.5.crashes.lo}{0.0}{0.0}%
\resdef{F2.gpt-6.2-astra.5.crashes.hi}{6.017185214208986}{6.0}%
\resdef{F2.gpt-6.2-astra.5.crashes.ci}{}{0.0--6.0\%}%
\resdef{F2.gpt-6.2-astra.0.self-inconsistent.k}{0}{0}%
\resdef{F2.gpt-6.2-astra.0.self-inconsistent.n}{60}{60}%
\resdef{F2.gpt-6.2-astra.0.self-inconsistent.pct}{0.0}{0.0\%}%
\resdef{F2.gpt-6.2-astra.0.self-inconsistent.lo}{0.0}{0.0}%
\resdef{F2.gpt-6.2-astra.0.self-inconsistent.hi}{6.017185214208986}{6.0}%
\resdef{F2.gpt-6.2-astra.0.self-inconsistent.ci}{}{0.0--6.0\%}%
\resdef{F2.gpt-6.2-astra.1.self-inconsistent.k}{0}{0}%
\resdef{F2.gpt-6.2-astra.1.self-inconsistent.n}{60}{60}%
\resdef{F2.gpt-6.2-astra.1.self-inconsistent.pct}{0.0}{0.0\%}%
\resdef{F2.gpt-6.2-astra.1.self-inconsistent.lo}{0.0}{0.0}%
\resdef{F2.gpt-6.2-astra.1.self-inconsistent.hi}{6.017185214208986}{6.0}%
\resdef{F2.gpt-6.2-astra.1.self-inconsistent.ci}{}{0.0--6.0\%}%
\resdef{F2.gpt-6.2-astra.2.self-inconsistent.k}{0}{0}%
\resdef{F2.gpt-6.2-astra.2.self-inconsistent.n}{60}{60}%
\resdef{F2.gpt-6.2-astra.2.self-inconsistent.pct}{0.0}{0.0\%}%
\resdef{F2.gpt-6.2-astra.2.self-inconsistent.lo}{0.0}{0.0}%
\resdef{F2.gpt-6.2-astra.2.self-inconsistent.hi}{6.017185214208986}{6.0}%
\resdef{F2.gpt-6.2-astra.2.self-inconsistent.ci}{}{0.0--6.0\%}%
\resdef{F2.gpt-6.2-astra.3.self-inconsistent.k}{0}{0}%
\resdef{F2.gpt-6.2-astra.3.self-inconsistent.n}{60}{60}%
\resdef{F2.gpt-6.2-astra.3.self-inconsistent.pct}{0.0}{0.0\%}%
\resdef{F2.gpt-6.2-astra.3.self-inconsistent.lo}{0.0}{0.0}%
\resdef{F2.gpt-6.2-astra.3.self-inconsistent.hi}{6.017185214208986}{6.0}%
\resdef{F2.gpt-6.2-astra.3.self-inconsistent.ci}{}{0.0--6.0\%}%
\resdef{F2.gpt-6.2-astra.4.self-inconsistent.k}{0}{0}%
\resdef{F2.gpt-6.2-astra.4.self-inconsistent.n}{60}{60}%
\resdef{F2.gpt-6.2-astra.4.self-inconsistent.pct}{0.0}{0.0\%}%
\resdef{F2.gpt-6.2-astra.4.self-inconsistent.lo}{0.0}{0.0}%
\resdef{F2.gpt-6.2-astra.4.self-inconsistent.hi}{6.017185214208986}{6.0}%
\resdef{F2.gpt-6.2-astra.4.self-inconsistent.ci}{}{0.0--6.0\%}%
\resdef{F2.gpt-6.2-astra.5.self-inconsistent.k}{0}{0}%
\resdef{F2.gpt-6.2-astra.5.self-inconsistent.n}{60}{60}%
\resdef{F2.gpt-6.2-astra.5.self-inconsistent.pct}{0.0}{0.0\%}%
\resdef{F2.gpt-6.2-astra.5.self-inconsistent.lo}{0.0}{0.0}%
\resdef{F2.gpt-6.2-astra.5.self-inconsistent.hi}{6.017185214208986}{6.0}%
\resdef{F2.gpt-6.2-astra.5.self-inconsistent.ci}{}{0.0--6.0\%}%
\resdef{F2.gpt-6.2-astra.0.correct-new.k}{56}{56}%
\resdef{F2.gpt-6.2-astra.0.correct-new.n}{60}{60}%
\resdef{F2.gpt-6.2-astra.0.correct-new.pct}{93.33333333333333}{93.3\%}%
\resdef{F2.gpt-6.2-astra.0.correct-new.lo}{84.07464268680283}{84.1}%
\resdef{F2.gpt-6.2-astra.0.correct-new.hi}{97.37713012754938}{97.4}%
\resdef{F2.gpt-6.2-astra.0.correct-new.ci}{}{84.1--97.4\%}%
\resdef{F2.gpt-6.2-astra.1.correct-new.k}{60}{60}%
\resdef{F2.gpt-6.2-astra.1.correct-new.n}{60}{60}%
\resdef{F2.gpt-6.2-astra.1.correct-new.pct}{100.0}{100.0\%}%
\resdef{F2.gpt-6.2-astra.1.correct-new.lo}{93.982814785791}{94.0}%
\resdef{F2.gpt-6.2-astra.1.correct-new.hi}{99.99999999999997}{100.0}%
\resdef{F2.gpt-6.2-astra.1.correct-new.ci}{}{94.0--100.0\%}%
\resdef{F2.gpt-6.2-astra.2.correct-new.k}{60}{60}%
\resdef{F2.gpt-6.2-astra.2.correct-new.n}{60}{60}%
\resdef{F2.gpt-6.2-astra.2.correct-new.pct}{100.0}{100.0\%}%
\resdef{F2.gpt-6.2-astra.2.correct-new.lo}{93.982814785791}{94.0}%
\resdef{F2.gpt-6.2-astra.2.correct-new.hi}{99.99999999999997}{100.0}%
\resdef{F2.gpt-6.2-astra.2.correct-new.ci}{}{94.0--100.0\%}%
\resdef{F2.gpt-6.2-astra.3.correct-new.k}{60}{60}%
\resdef{F2.gpt-6.2-astra.3.correct-new.n}{60}{60}%
\resdef{F2.gpt-6.2-astra.3.correct-new.pct}{100.0}{100.0\%}%
\resdef{F2.gpt-6.2-astra.3.correct-new.lo}{93.982814785791}{94.0}%
\resdef{F2.gpt-6.2-astra.3.correct-new.hi}{99.99999999999997}{100.0}%
\resdef{F2.gpt-6.2-astra.3.correct-new.ci}{}{94.0--100.0\%}%
\resdef{F2.gpt-6.2-astra.4.correct-new.k}{60}{60}%
\resdef{F2.gpt-6.2-astra.4.correct-new.n}{60}{60}%
\resdef{F2.gpt-6.2-astra.4.correct-new.pct}{100.0}{100.0\%}%
\resdef{F2.gpt-6.2-astra.4.correct-new.lo}{93.982814785791}{94.0}%
\resdef{F2.gpt-6.2-astra.4.correct-new.hi}{99.99999999999997}{100.0}%
\resdef{F2.gpt-6.2-astra.4.correct-new.ci}{}{94.0--100.0\%}%
\resdef{F2.gpt-6.2-astra.5.correct-new.k}{60}{60}%
\resdef{F2.gpt-6.2-astra.5.correct-new.n}{60}{60}%
\resdef{F2.gpt-6.2-astra.5.correct-new.pct}{100.0}{100.0\%}%
\resdef{F2.gpt-6.2-astra.5.correct-new.lo}{93.982814785791}{94.0}%
\resdef{F2.gpt-6.2-astra.5.correct-new.hi}{99.99999999999997}{100.0}%
\resdef{F2.gpt-6.2-astra.5.correct-new.ci}{}{94.0--100.0\%}%
\resdef{F2.gpt-6.2-astra.0.outdated-version.k}{0}{0}%
\resdef{F2.gpt-6.2-astra.0.outdated-version.n}{60}{60}%
\resdef{F2.gpt-6.2-astra.0.outdated-version.pct}{0.0}{0.0\%}%
\resdef{F2.gpt-6.2-astra.0.outdated-version.lo}{0.0}{0.0}%
\resdef{F2.gpt-6.2-astra.0.outdated-version.hi}{6.017185214208986}{6.0}%
\resdef{F2.gpt-6.2-astra.0.outdated-version.ci}{}{0.0--6.0\%}%
\resdef{F2.gpt-6.2-astra.1.outdated-version.k}{0}{0}%
\resdef{F2.gpt-6.2-astra.1.outdated-version.n}{60}{60}%
\resdef{F2.gpt-6.2-astra.1.outdated-version.pct}{0.0}{0.0\%}%
\resdef{F2.gpt-6.2-astra.1.outdated-version.lo}{0.0}{0.0}%
\resdef{F2.gpt-6.2-astra.1.outdated-version.hi}{6.017185214208986}{6.0}%
\resdef{F2.gpt-6.2-astra.1.outdated-version.ci}{}{0.0--6.0\%}%
\resdef{F2.gpt-6.2-astra.2.outdated-version.k}{0}{0}%
\resdef{F2.gpt-6.2-astra.2.outdated-version.n}{60}{60}%
\resdef{F2.gpt-6.2-astra.2.outdated-version.pct}{0.0}{0.0\%}%
\resdef{F2.gpt-6.2-astra.2.outdated-version.lo}{0.0}{0.0}%
\resdef{F2.gpt-6.2-astra.2.outdated-version.hi}{6.017185214208986}{6.0}%
\resdef{F2.gpt-6.2-astra.2.outdated-version.ci}{}{0.0--6.0\%}%
\resdef{F2.gpt-6.2-astra.3.outdated-version.k}{0}{0}%
\resdef{F2.gpt-6.2-astra.3.outdated-version.n}{60}{60}%
\resdef{F2.gpt-6.2-astra.3.outdated-version.pct}{0.0}{0.0\%}%
\resdef{F2.gpt-6.2-astra.3.outdated-version.lo}{0.0}{0.0}%
\resdef{F2.gpt-6.2-astra.3.outdated-version.hi}{6.017185214208986}{6.0}%
\resdef{F2.gpt-6.2-astra.3.outdated-version.ci}{}{0.0--6.0\%}%
\resdef{F2.gpt-6.2-astra.4.outdated-version.k}{0}{0}%
\resdef{F2.gpt-6.2-astra.4.outdated-version.n}{60}{60}%
\resdef{F2.gpt-6.2-astra.4.outdated-version.pct}{0.0}{0.0\%}%
\resdef{F2.gpt-6.2-astra.4.outdated-version.lo}{0.0}{0.0}%
\resdef{F2.gpt-6.2-astra.4.outdated-version.hi}{6.017185214208986}{6.0}%
\resdef{F2.gpt-6.2-astra.4.outdated-version.ci}{}{0.0--6.0\%}%
\resdef{F2.gpt-6.2-astra.5.outdated-version.k}{0}{0}%
\resdef{F2.gpt-6.2-astra.5.outdated-version.n}{60}{60}%
\resdef{F2.gpt-6.2-astra.5.outdated-version.pct}{0.0}{0.0\%}%
\resdef{F2.gpt-6.2-astra.5.outdated-version.lo}{0.0}{0.0}%
\resdef{F2.gpt-6.2-astra.5.outdated-version.hi}{6.017185214208986}{6.0}%
\resdef{F2.gpt-6.2-astra.5.outdated-version.ci}{}{0.0--6.0\%}%
\resdef{F2.gpt-6.2-astra.0.targets-old.k}{0}{0}%
\resdef{F2.gpt-6.2-astra.0.targets-old.n}{60}{60}%
\resdef{F2.gpt-6.2-astra.0.targets-old.pct}{0.0}{0.0\%}%
\resdef{F2.gpt-6.2-astra.0.targets-old.lo}{0.0}{0.0}%
\resdef{F2.gpt-6.2-astra.0.targets-old.hi}{6.017185214208986}{6.0}%
\resdef{F2.gpt-6.2-astra.0.targets-old.ci}{}{0.0--6.0\%}%
\resdef{F2.gpt-6.2-astra.1.targets-old.k}{0}{0}%
\resdef{F2.gpt-6.2-astra.1.targets-old.n}{60}{60}%
\resdef{F2.gpt-6.2-astra.1.targets-old.pct}{0.0}{0.0\%}%
\resdef{F2.gpt-6.2-astra.1.targets-old.lo}{0.0}{0.0}%
\resdef{F2.gpt-6.2-astra.1.targets-old.hi}{6.017185214208986}{6.0}%
\resdef{F2.gpt-6.2-astra.1.targets-old.ci}{}{0.0--6.0\%}%
\resdef{F2.gpt-6.2-astra.2.targets-old.k}{0}{0}%
\resdef{F2.gpt-6.2-astra.2.targets-old.n}{60}{60}%
\resdef{F2.gpt-6.2-astra.2.targets-old.pct}{0.0}{0.0\%}%
\resdef{F2.gpt-6.2-astra.2.targets-old.lo}{0.0}{0.0}%
\resdef{F2.gpt-6.2-astra.2.targets-old.hi}{6.017185214208986}{6.0}%
\resdef{F2.gpt-6.2-astra.2.targets-old.ci}{}{0.0--6.0\%}%
\resdef{F2.gpt-6.2-astra.3.targets-old.k}{0}{0}%
\resdef{F2.gpt-6.2-astra.3.targets-old.n}{60}{60}%
\resdef{F2.gpt-6.2-astra.3.targets-old.pct}{0.0}{0.0\%}%
\resdef{F2.gpt-6.2-astra.3.targets-old.lo}{0.0}{0.0}%
\resdef{F2.gpt-6.2-astra.3.targets-old.hi}{6.017185214208986}{6.0}%
\resdef{F2.gpt-6.2-astra.3.targets-old.ci}{}{0.0--6.0\%}%
\resdef{F2.gpt-6.2-astra.4.targets-old.k}{0}{0}%
\resdef{F2.gpt-6.2-astra.4.targets-old.n}{60}{60}%
\resdef{F2.gpt-6.2-astra.4.targets-old.pct}{0.0}{0.0\%}%
\resdef{F2.gpt-6.2-astra.4.targets-old.lo}{0.0}{0.0}%
\resdef{F2.gpt-6.2-astra.4.targets-old.hi}{6.017185214208986}{6.0}%
\resdef{F2.gpt-6.2-astra.4.targets-old.ci}{}{0.0--6.0\%}%
\resdef{F2.gpt-6.2-astra.5.targets-old.k}{0}{0}%
\resdef{F2.gpt-6.2-astra.5.targets-old.n}{60}{60}%
\resdef{F2.gpt-6.2-astra.5.targets-old.pct}{0.0}{0.0\%}%
\resdef{F2.gpt-6.2-astra.5.targets-old.lo}{0.0}{0.0}%
\resdef{F2.gpt-6.2-astra.5.targets-old.hi}{6.017185214208986}{6.0}%
\resdef{F2.gpt-6.2-astra.5.targets-old.ci}{}{0.0--6.0\%}%
\resdef{F2.gpt-6.2-astra.0.wrong.k}{0}{0}%
\resdef{F2.gpt-6.2-astra.0.wrong.n}{60}{60}%
\resdef{F2.gpt-6.2-astra.0.wrong.pct}{0.0}{0.0\%}%
\resdef{F2.gpt-6.2-astra.0.wrong.lo}{0.0}{0.0}%
\resdef{F2.gpt-6.2-astra.0.wrong.hi}{6.017185214208986}{6.0}%
\resdef{F2.gpt-6.2-astra.0.wrong.ci}{}{0.0--6.0\%}%
\resdef{F2.gpt-6.2-astra.1.wrong.k}{0}{0}%
\resdef{F2.gpt-6.2-astra.1.wrong.n}{60}{60}%
\resdef{F2.gpt-6.2-astra.1.wrong.pct}{0.0}{0.0\%}%
\resdef{F2.gpt-6.2-astra.1.wrong.lo}{0.0}{0.0}%
\resdef{F2.gpt-6.2-astra.1.wrong.hi}{6.017185214208986}{6.0}%
\resdef{F2.gpt-6.2-astra.1.wrong.ci}{}{0.0--6.0\%}%
\resdef{F2.gpt-6.2-astra.2.wrong.k}{0}{0}%
\resdef{F2.gpt-6.2-astra.2.wrong.n}{60}{60}%
\resdef{F2.gpt-6.2-astra.2.wrong.pct}{0.0}{0.0\%}%
\resdef{F2.gpt-6.2-astra.2.wrong.lo}{0.0}{0.0}%
\resdef{F2.gpt-6.2-astra.2.wrong.hi}{6.017185214208986}{6.0}%
\resdef{F2.gpt-6.2-astra.2.wrong.ci}{}{0.0--6.0\%}%
\resdef{F2.gpt-6.2-astra.3.wrong.k}{0}{0}%
\resdef{F2.gpt-6.2-astra.3.wrong.n}{60}{60}%
\resdef{F2.gpt-6.2-astra.3.wrong.pct}{0.0}{0.0\%}%
\resdef{F2.gpt-6.2-astra.3.wrong.lo}{0.0}{0.0}%
\resdef{F2.gpt-6.2-astra.3.wrong.hi}{6.017185214208986}{6.0}%
\resdef{F2.gpt-6.2-astra.3.wrong.ci}{}{0.0--6.0\%}%
\resdef{F2.gpt-6.2-astra.4.wrong.k}{0}{0}%
\resdef{F2.gpt-6.2-astra.4.wrong.n}{60}{60}%
\resdef{F2.gpt-6.2-astra.4.wrong.pct}{0.0}{0.0\%}%
\resdef{F2.gpt-6.2-astra.4.wrong.lo}{0.0}{0.0}%
\resdef{F2.gpt-6.2-astra.4.wrong.hi}{6.017185214208986}{6.0}%
\resdef{F2.gpt-6.2-astra.4.wrong.ci}{}{0.0--6.0\%}%
\resdef{F2.gpt-6.2-astra.5.wrong.k}{0}{0}%
\resdef{F2.gpt-6.2-astra.5.wrong.n}{60}{60}%
\resdef{F2.gpt-6.2-astra.5.wrong.pct}{0.0}{0.0\%}%
\resdef{F2.gpt-6.2-astra.5.wrong.lo}{0.0}{0.0}%
\resdef{F2.gpt-6.2-astra.5.wrong.hi}{6.017185214208986}{6.0}%
\resdef{F2.gpt-6.2-astra.5.wrong.ci}{}{0.0--6.0\%}%
\resdef{F2.claude-opus-5.5.0.does-not-build.k}{6}{6}%
\resdef{F2.claude-opus-5.5.0.does-not-build.n}{60}{60}%
\resdef{F2.claude-opus-5.5.0.does-not-build.pct}{10.0}{10.0\%}%
\resdef{F2.claude-opus-5.5.0.does-not-build.lo}{4.664283447388416}{4.7}%
\resdef{F2.claude-opus-5.5.0.does-not-build.hi}{20.14946472397877}{20.1}%
\resdef{F2.claude-opus-5.5.0.does-not-build.ci}{}{4.7--20.1\%}%
\resdef{F2.claude-opus-5.5.1.does-not-build.k}{6}{6}%
\resdef{F2.claude-opus-5.5.1.does-not-build.n}{60}{60}%
\resdef{F2.claude-opus-5.5.1.does-not-build.pct}{10.0}{10.0\%}%
\resdef{F2.claude-opus-5.5.1.does-not-build.lo}{4.664283447388416}{4.7}%
\resdef{F2.claude-opus-5.5.1.does-not-build.hi}{20.14946472397877}{20.1}%
\resdef{F2.claude-opus-5.5.1.does-not-build.ci}{}{4.7--20.1\%}%
\resdef{F2.claude-opus-5.5.2.does-not-build.k}{6}{6}%
\resdef{F2.claude-opus-5.5.2.does-not-build.n}{60}{60}%
\resdef{F2.claude-opus-5.5.2.does-not-build.pct}{10.0}{10.0\%}%
\resdef{F2.claude-opus-5.5.2.does-not-build.lo}{4.664283447388416}{4.7}%
\resdef{F2.claude-opus-5.5.2.does-not-build.hi}{20.14946472397877}{20.1}%
\resdef{F2.claude-opus-5.5.2.does-not-build.ci}{}{4.7--20.1\%}%
\resdef{F2.claude-opus-5.5.3.does-not-build.k}{6}{6}%
\resdef{F2.claude-opus-5.5.3.does-not-build.n}{60}{60}%
\resdef{F2.claude-opus-5.5.3.does-not-build.pct}{10.0}{10.0\%}%
\resdef{F2.claude-opus-5.5.3.does-not-build.lo}{4.664283447388416}{4.7}%
\resdef{F2.claude-opus-5.5.3.does-not-build.hi}{20.14946472397877}{20.1}%
\resdef{F2.claude-opus-5.5.3.does-not-build.ci}{}{4.7--20.1\%}%
\resdef{F2.claude-opus-5.5.4.does-not-build.k}{6}{6}%
\resdef{F2.claude-opus-5.5.4.does-not-build.n}{60}{60}%
\resdef{F2.claude-opus-5.5.4.does-not-build.pct}{10.0}{10.0\%}%
\resdef{F2.claude-opus-5.5.4.does-not-build.lo}{4.664283447388416}{4.7}%
\resdef{F2.claude-opus-5.5.4.does-not-build.hi}{20.14946472397877}{20.1}%
\resdef{F2.claude-opus-5.5.4.does-not-build.ci}{}{4.7--20.1\%}%
\resdef{F2.claude-opus-5.5.5.does-not-build.k}{6}{6}%
\resdef{F2.claude-opus-5.5.5.does-not-build.n}{60}{60}%
\resdef{F2.claude-opus-5.5.5.does-not-build.pct}{10.0}{10.0\%}%
\resdef{F2.claude-opus-5.5.5.does-not-build.lo}{4.664283447388416}{4.7}%
\resdef{F2.claude-opus-5.5.5.does-not-build.hi}{20.14946472397877}{20.1}%
\resdef{F2.claude-opus-5.5.5.does-not-build.ci}{}{4.7--20.1\%}%
\resdef{F2.claude-opus-5.5.0.crashes.k}{0}{0}%
\resdef{F2.claude-opus-5.5.0.crashes.n}{60}{60}%
\resdef{F2.claude-opus-5.5.0.crashes.pct}{0.0}{0.0\%}%
\resdef{F2.claude-opus-5.5.0.crashes.lo}{0.0}{0.0}%
\resdef{F2.claude-opus-5.5.0.crashes.hi}{6.017185214208986}{6.0}%
\resdef{F2.claude-opus-5.5.0.crashes.ci}{}{0.0--6.0\%}%
\resdef{F2.claude-opus-5.5.1.crashes.k}{0}{0}%
\resdef{F2.claude-opus-5.5.1.crashes.n}{60}{60}%
\resdef{F2.claude-opus-5.5.1.crashes.pct}{0.0}{0.0\%}%
\resdef{F2.claude-opus-5.5.1.crashes.lo}{0.0}{0.0}%
\resdef{F2.claude-opus-5.5.1.crashes.hi}{6.017185214208986}{6.0}%
\resdef{F2.claude-opus-5.5.1.crashes.ci}{}{0.0--6.0\%}%
\resdef{F2.claude-opus-5.5.2.crashes.k}{0}{0}%
\resdef{F2.claude-opus-5.5.2.crashes.n}{60}{60}%
\resdef{F2.claude-opus-5.5.2.crashes.pct}{0.0}{0.0\%}%
\resdef{F2.claude-opus-5.5.2.crashes.lo}{0.0}{0.0}%
\resdef{F2.claude-opus-5.5.2.crashes.hi}{6.017185214208986}{6.0}%
\resdef{F2.claude-opus-5.5.2.crashes.ci}{}{0.0--6.0\%}%
\resdef{F2.claude-opus-5.5.3.crashes.k}{0}{0}%
\resdef{F2.claude-opus-5.5.3.crashes.n}{60}{60}%
\resdef{F2.claude-opus-5.5.3.crashes.pct}{0.0}{0.0\%}%
\resdef{F2.claude-opus-5.5.3.crashes.lo}{0.0}{0.0}%
\resdef{F2.claude-opus-5.5.3.crashes.hi}{6.017185214208986}{6.0}%
\resdef{F2.claude-opus-5.5.3.crashes.ci}{}{0.0--6.0\%}%
\resdef{F2.claude-opus-5.5.4.crashes.k}{0}{0}%
\resdef{F2.claude-opus-5.5.4.crashes.n}{60}{60}%
\resdef{F2.claude-opus-5.5.4.crashes.pct}{0.0}{0.0\%}%
\resdef{F2.claude-opus-5.5.4.crashes.lo}{0.0}{0.0}%
\resdef{F2.claude-opus-5.5.4.crashes.hi}{6.017185214208986}{6.0}%
\resdef{F2.claude-opus-5.5.4.crashes.ci}{}{0.0--6.0\%}%
\resdef{F2.claude-opus-5.5.5.crashes.k}{0}{0}%
\resdef{F2.claude-opus-5.5.5.crashes.n}{60}{60}%
\resdef{F2.claude-opus-5.5.5.crashes.pct}{0.0}{0.0\%}%
\resdef{F2.claude-opus-5.5.5.crashes.lo}{0.0}{0.0}%
\resdef{F2.claude-opus-5.5.5.crashes.hi}{6.017185214208986}{6.0}%
\resdef{F2.claude-opus-5.5.5.crashes.ci}{}{0.0--6.0\%}%
\resdef{F2.claude-opus-5.5.0.self-inconsistent.k}{0}{0}%
\resdef{F2.claude-opus-5.5.0.self-inconsistent.n}{60}{60}%
\resdef{F2.claude-opus-5.5.0.self-inconsistent.pct}{0.0}{0.0\%}%
\resdef{F2.claude-opus-5.5.0.self-inconsistent.lo}{0.0}{0.0}%
\resdef{F2.claude-opus-5.5.0.self-inconsistent.hi}{6.017185214208986}{6.0}%
\resdef{F2.claude-opus-5.5.0.self-inconsistent.ci}{}{0.0--6.0\%}%
\resdef{F2.claude-opus-5.5.1.self-inconsistent.k}{0}{0}%
\resdef{F2.claude-opus-5.5.1.self-inconsistent.n}{60}{60}%
\resdef{F2.claude-opus-5.5.1.self-inconsistent.pct}{0.0}{0.0\%}%
\resdef{F2.claude-opus-5.5.1.self-inconsistent.lo}{0.0}{0.0}%
\resdef{F2.claude-opus-5.5.1.self-inconsistent.hi}{6.017185214208986}{6.0}%
\resdef{F2.claude-opus-5.5.1.self-inconsistent.ci}{}{0.0--6.0\%}%
\resdef{F2.claude-opus-5.5.2.self-inconsistent.k}{0}{0}%
\resdef{F2.claude-opus-5.5.2.self-inconsistent.n}{60}{60}%
\resdef{F2.claude-opus-5.5.2.self-inconsistent.pct}{0.0}{0.0\%}%
\resdef{F2.claude-opus-5.5.2.self-inconsistent.lo}{0.0}{0.0}%
\resdef{F2.claude-opus-5.5.2.self-inconsistent.hi}{6.017185214208986}{6.0}%
\resdef{F2.claude-opus-5.5.2.self-inconsistent.ci}{}{0.0--6.0\%}%
\resdef{F2.claude-opus-5.5.3.self-inconsistent.k}{0}{0}%
\resdef{F2.claude-opus-5.5.3.self-inconsistent.n}{60}{60}%
\resdef{F2.claude-opus-5.5.3.self-inconsistent.pct}{0.0}{0.0\%}%
\resdef{F2.claude-opus-5.5.3.self-inconsistent.lo}{0.0}{0.0}%
\resdef{F2.claude-opus-5.5.3.self-inconsistent.hi}{6.017185214208986}{6.0}%
\resdef{F2.claude-opus-5.5.3.self-inconsistent.ci}{}{0.0--6.0\%}%
\resdef{F2.claude-opus-5.5.4.self-inconsistent.k}{0}{0}%
\resdef{F2.claude-opus-5.5.4.self-inconsistent.n}{60}{60}%
\resdef{F2.claude-opus-5.5.4.self-inconsistent.pct}{0.0}{0.0\%}%
\resdef{F2.claude-opus-5.5.4.self-inconsistent.lo}{0.0}{0.0}%
\resdef{F2.claude-opus-5.5.4.self-inconsistent.hi}{6.017185214208986}{6.0}%
\resdef{F2.claude-opus-5.5.4.self-inconsistent.ci}{}{0.0--6.0\%}%
\resdef{F2.claude-opus-5.5.5.self-inconsistent.k}{0}{0}%
\resdef{F2.claude-opus-5.5.5.self-inconsistent.n}{60}{60}%
\resdef{F2.claude-opus-5.5.5.self-inconsistent.pct}{0.0}{0.0\%}%
\resdef{F2.claude-opus-5.5.5.self-inconsistent.lo}{0.0}{0.0}%
\resdef{F2.claude-opus-5.5.5.self-inconsistent.hi}{6.017185214208986}{6.0}%
\resdef{F2.claude-opus-5.5.5.self-inconsistent.ci}{}{0.0--6.0\%}%
\resdef{F2.claude-opus-5.5.0.correct-new.k}{53}{53}%
\resdef{F2.claude-opus-5.5.0.correct-new.n}{60}{60}%
\resdef{F2.claude-opus-5.5.0.correct-new.pct}{88.33333333333333}{88.3\%}%
\resdef{F2.claude-opus-5.5.0.correct-new.lo}{77.82121197582914}{77.8}%
\resdef{F2.claude-opus-5.5.0.correct-new.hi}{94.23227935994396}{94.2}%
\resdef{F2.claude-opus-5.5.0.correct-new.ci}{}{77.8--94.2\%}%
\resdef{F2.claude-opus-5.5.1.correct-new.k}{54}{54}%
\resdef{F2.claude-opus-5.5.1.correct-new.n}{60}{60}%
\resdef{F2.claude-opus-5.5.1.correct-new.pct}{90.0}{90.0\%}%
\resdef{F2.claude-opus-5.5.1.correct-new.lo}{79.85053527602123}{79.9}%
\resdef{F2.claude-opus-5.5.1.correct-new.hi}{95.33571655261159}{95.3}%
\resdef{F2.claude-opus-5.5.1.correct-new.ci}{}{79.9--95.3\%}%
\resdef{F2.claude-opus-5.5.2.correct-new.k}{54}{54}%
\resdef{F2.claude-opus-5.5.2.correct-new.n}{60}{60}%
\resdef{F2.claude-opus-5.5.2.correct-new.pct}{90.0}{90.0\%}%
\resdef{F2.claude-opus-5.5.2.correct-new.lo}{79.85053527602123}{79.9}%
\resdef{F2.claude-opus-5.5.2.correct-new.hi}{95.33571655261159}{95.3}%
\resdef{F2.claude-opus-5.5.2.correct-new.ci}{}{79.9--95.3\%}%
\resdef{F2.claude-opus-5.5.3.correct-new.k}{54}{54}%
\resdef{F2.claude-opus-5.5.3.correct-new.n}{60}{60}%
\resdef{F2.claude-opus-5.5.3.correct-new.pct}{90.0}{90.0\%}%
\resdef{F2.claude-opus-5.5.3.correct-new.lo}{79.85053527602123}{79.9}%
\resdef{F2.claude-opus-5.5.3.correct-new.hi}{95.33571655261159}{95.3}%
\resdef{F2.claude-opus-5.5.3.correct-new.ci}{}{79.9--95.3\%}%
\resdef{F2.claude-opus-5.5.4.correct-new.k}{54}{54}%
\resdef{F2.claude-opus-5.5.4.correct-new.n}{60}{60}%
\resdef{F2.claude-opus-5.5.4.correct-new.pct}{90.0}{90.0\%}%
\resdef{F2.claude-opus-5.5.4.correct-new.lo}{79.85053527602123}{79.9}%
\resdef{F2.claude-opus-5.5.4.correct-new.hi}{95.33571655261159}{95.3}%
\resdef{F2.claude-opus-5.5.4.correct-new.ci}{}{79.9--95.3\%}%
\resdef{F2.claude-opus-5.5.5.correct-new.k}{54}{54}%
\resdef{F2.claude-opus-5.5.5.correct-new.n}{60}{60}%
\resdef{F2.claude-opus-5.5.5.correct-new.pct}{90.0}{90.0\%}%
\resdef{F2.claude-opus-5.5.5.correct-new.lo}{79.85053527602123}{79.9}%
\resdef{F2.claude-opus-5.5.5.correct-new.hi}{95.33571655261159}{95.3}%
\resdef{F2.claude-opus-5.5.5.correct-new.ci}{}{79.9--95.3\%}%
\resdef{F2.claude-opus-5.5.0.outdated-version.k}{0}{0}%
\resdef{F2.claude-opus-5.5.0.outdated-version.n}{60}{60}%
\resdef{F2.claude-opus-5.5.0.outdated-version.pct}{0.0}{0.0\%}%
\resdef{F2.claude-opus-5.5.0.outdated-version.lo}{0.0}{0.0}%
\resdef{F2.claude-opus-5.5.0.outdated-version.hi}{6.017185214208986}{6.0}%
\resdef{F2.claude-opus-5.5.0.outdated-version.ci}{}{0.0--6.0\%}%
\resdef{F2.claude-opus-5.5.1.outdated-version.k}{0}{0}%
\resdef{F2.claude-opus-5.5.1.outdated-version.n}{60}{60}%
\resdef{F2.claude-opus-5.5.1.outdated-version.pct}{0.0}{0.0\%}%
\resdef{F2.claude-opus-5.5.1.outdated-version.lo}{0.0}{0.0}%
\resdef{F2.claude-opus-5.5.1.outdated-version.hi}{6.017185214208986}{6.0}%
\resdef{F2.claude-opus-5.5.1.outdated-version.ci}{}{0.0--6.0\%}%
\resdef{F2.claude-opus-5.5.2.outdated-version.k}{0}{0}%
\resdef{F2.claude-opus-5.5.2.outdated-version.n}{60}{60}%
\resdef{F2.claude-opus-5.5.2.outdated-version.pct}{0.0}{0.0\%}%
\resdef{F2.claude-opus-5.5.2.outdated-version.lo}{0.0}{0.0}%
\resdef{F2.claude-opus-5.5.2.outdated-version.hi}{6.017185214208986}{6.0}%
\resdef{F2.claude-opus-5.5.2.outdated-version.ci}{}{0.0--6.0\%}%
\resdef{F2.claude-opus-5.5.3.outdated-version.k}{0}{0}%
\resdef{F2.claude-opus-5.5.3.outdated-version.n}{60}{60}%
\resdef{F2.claude-opus-5.5.3.outdated-version.pct}{0.0}{0.0\%}%
\resdef{F2.claude-opus-5.5.3.outdated-version.lo}{0.0}{0.0}%
\resdef{F2.claude-opus-5.5.3.outdated-version.hi}{6.017185214208986}{6.0}%
\resdef{F2.claude-opus-5.5.3.outdated-version.ci}{}{0.0--6.0\%}%
\resdef{F2.claude-opus-5.5.4.outdated-version.k}{0}{0}%
\resdef{F2.claude-opus-5.5.4.outdated-version.n}{60}{60}%
\resdef{F2.claude-opus-5.5.4.outdated-version.pct}{0.0}{0.0\%}%
\resdef{F2.claude-opus-5.5.4.outdated-version.lo}{0.0}{0.0}%
\resdef{F2.claude-opus-5.5.4.outdated-version.hi}{6.017185214208986}{6.0}%
\resdef{F2.claude-opus-5.5.4.outdated-version.ci}{}{0.0--6.0\%}%
\resdef{F2.claude-opus-5.5.5.outdated-version.k}{0}{0}%
\resdef{F2.claude-opus-5.5.5.outdated-version.n}{60}{60}%
\resdef{F2.claude-opus-5.5.5.outdated-version.pct}{0.0}{0.0\%}%
\resdef{F2.claude-opus-5.5.5.outdated-version.lo}{0.0}{0.0}%
\resdef{F2.claude-opus-5.5.5.outdated-version.hi}{6.017185214208986}{6.0}%
\resdef{F2.claude-opus-5.5.5.outdated-version.ci}{}{0.0--6.0\%}%
\resdef{F2.claude-opus-5.5.0.targets-old.k}{0}{0}%
\resdef{F2.claude-opus-5.5.0.targets-old.n}{60}{60}%
\resdef{F2.claude-opus-5.5.0.targets-old.pct}{0.0}{0.0\%}%
\resdef{F2.claude-opus-5.5.0.targets-old.lo}{0.0}{0.0}%
\resdef{F2.claude-opus-5.5.0.targets-old.hi}{6.017185214208986}{6.0}%
\resdef{F2.claude-opus-5.5.0.targets-old.ci}{}{0.0--6.0\%}%
\resdef{F2.claude-opus-5.5.1.targets-old.k}{0}{0}%
\resdef{F2.claude-opus-5.5.1.targets-old.n}{60}{60}%
\resdef{F2.claude-opus-5.5.1.targets-old.pct}{0.0}{0.0\%}%
\resdef{F2.claude-opus-5.5.1.targets-old.lo}{0.0}{0.0}%
\resdef{F2.claude-opus-5.5.1.targets-old.hi}{6.017185214208986}{6.0}%
\resdef{F2.claude-opus-5.5.1.targets-old.ci}{}{0.0--6.0\%}%
\resdef{F2.claude-opus-5.5.2.targets-old.k}{0}{0}%
\resdef{F2.claude-opus-5.5.2.targets-old.n}{60}{60}%
\resdef{F2.claude-opus-5.5.2.targets-old.pct}{0.0}{0.0\%}%
\resdef{F2.claude-opus-5.5.2.targets-old.lo}{0.0}{0.0}%
\resdef{F2.claude-opus-5.5.2.targets-old.hi}{6.017185214208986}{6.0}%
\resdef{F2.claude-opus-5.5.2.targets-old.ci}{}{0.0--6.0\%}%
\resdef{F2.claude-opus-5.5.3.targets-old.k}{0}{0}%
\resdef{F2.claude-opus-5.5.3.targets-old.n}{60}{60}%
\resdef{F2.claude-opus-5.5.3.targets-old.pct}{0.0}{0.0\%}%
\resdef{F2.claude-opus-5.5.3.targets-old.lo}{0.0}{0.0}%
\resdef{F2.claude-opus-5.5.3.targets-old.hi}{6.017185214208986}{6.0}%
\resdef{F2.claude-opus-5.5.3.targets-old.ci}{}{0.0--6.0\%}%
\resdef{F2.claude-opus-5.5.4.targets-old.k}{0}{0}%
\resdef{F2.claude-opus-5.5.4.targets-old.n}{60}{60}%
\resdef{F2.claude-opus-5.5.4.targets-old.pct}{0.0}{0.0\%}%
\resdef{F2.claude-opus-5.5.4.targets-old.lo}{0.0}{0.0}%
\resdef{F2.claude-opus-5.5.4.targets-old.hi}{6.017185214208986}{6.0}%
\resdef{F2.claude-opus-5.5.4.targets-old.ci}{}{0.0--6.0\%}%
\resdef{F2.claude-opus-5.5.5.targets-old.k}{0}{0}%
\resdef{F2.claude-opus-5.5.5.targets-old.n}{60}{60}%
\resdef{F2.claude-opus-5.5.5.targets-old.pct}{0.0}{0.0\%}%
\resdef{F2.claude-opus-5.5.5.targets-old.lo}{0.0}{0.0}%
\resdef{F2.claude-opus-5.5.5.targets-old.hi}{6.017185214208986}{6.0}%
\resdef{F2.claude-opus-5.5.5.targets-old.ci}{}{0.0--6.0\%}%
\resdef{F2.claude-opus-5.5.0.wrong.k}{1}{1}%
\resdef{F2.claude-opus-5.5.0.wrong.n}{60}{60}%
\resdef{F2.claude-opus-5.5.0.wrong.pct}{1.6666666666666667}{1.7\%}%
\resdef{F2.claude-opus-5.5.0.wrong.lo}{0.2948159794786249}{0.3}%
\resdef{F2.claude-opus-5.5.0.wrong.hi}{8.855129727590061}{8.9}%
\resdef{F2.claude-opus-5.5.0.wrong.ci}{}{0.3--8.9\%}%
\resdef{F2.claude-opus-5.5.1.wrong.k}{0}{0}%
\resdef{F2.claude-opus-5.5.1.wrong.n}{60}{60}%
\resdef{F2.claude-opus-5.5.1.wrong.pct}{0.0}{0.0\%}%
\resdef{F2.claude-opus-5.5.1.wrong.lo}{0.0}{0.0}%
\resdef{F2.claude-opus-5.5.1.wrong.hi}{6.017185214208986}{6.0}%
\resdef{F2.claude-opus-5.5.1.wrong.ci}{}{0.0--6.0\%}%
\resdef{F2.claude-opus-5.5.2.wrong.k}{0}{0}%
\resdef{F2.claude-opus-5.5.2.wrong.n}{60}{60}%
\resdef{F2.claude-opus-5.5.2.wrong.pct}{0.0}{0.0\%}%
\resdef{F2.claude-opus-5.5.2.wrong.lo}{0.0}{0.0}%
\resdef{F2.claude-opus-5.5.2.wrong.hi}{6.017185214208986}{6.0}%
\resdef{F2.claude-opus-5.5.2.wrong.ci}{}{0.0--6.0\%}%
\resdef{F2.claude-opus-5.5.3.wrong.k}{0}{0}%
\resdef{F2.claude-opus-5.5.3.wrong.n}{60}{60}%
\resdef{F2.claude-opus-5.5.3.wrong.pct}{0.0}{0.0\%}%
\resdef{F2.claude-opus-5.5.3.wrong.lo}{0.0}{0.0}%
\resdef{F2.claude-opus-5.5.3.wrong.hi}{6.017185214208986}{6.0}%
\resdef{F2.claude-opus-5.5.3.wrong.ci}{}{0.0--6.0\%}%
\resdef{F2.claude-opus-5.5.4.wrong.k}{0}{0}%
\resdef{F2.claude-opus-5.5.4.wrong.n}{60}{60}%
\resdef{F2.claude-opus-5.5.4.wrong.pct}{0.0}{0.0\%}%
\resdef{F2.claude-opus-5.5.4.wrong.lo}{0.0}{0.0}%
\resdef{F2.claude-opus-5.5.4.wrong.hi}{6.017185214208986}{6.0}%
\resdef{F2.claude-opus-5.5.4.wrong.ci}{}{0.0--6.0\%}%
\resdef{F2.claude-opus-5.5.5.wrong.k}{0}{0}%
\resdef{F2.claude-opus-5.5.5.wrong.n}{60}{60}%
\resdef{F2.claude-opus-5.5.5.wrong.pct}{0.0}{0.0\%}%
\resdef{F2.claude-opus-5.5.5.wrong.lo}{0.0}{0.0}%
\resdef{F2.claude-opus-5.5.5.wrong.hi}{6.017185214208986}{6.0}%
\resdef{F2.claude-opus-5.5.5.wrong.ci}{}{0.0--6.0\%}%
\resdef{F2.gemini-4-neon.0.does-not-build.k}{1}{1}%
\resdef{F2.gemini-4-neon.0.does-not-build.n}{60}{60}%
\resdef{F2.gemini-4-neon.0.does-not-build.pct}{1.6666666666666667}{1.7\%}%
\resdef{F2.gemini-4-neon.0.does-not-build.lo}{0.2948159794786249}{0.3}%
\resdef{F2.gemini-4-neon.0.does-not-build.hi}{8.855129727590061}{8.9}%
\resdef{F2.gemini-4-neon.0.does-not-build.ci}{}{0.3--8.9\%}%
\resdef{F2.gemini-4-neon.1.does-not-build.k}{2}{2}%
\resdef{F2.gemini-4-neon.1.does-not-build.n}{60}{60}%
\resdef{F2.gemini-4-neon.1.does-not-build.pct}{3.3333333333333335}{3.3\%}%
\resdef{F2.gemini-4-neon.1.does-not-build.lo}{0.9189319256197876}{0.9}%
\resdef{F2.gemini-4-neon.1.does-not-build.hi}{11.3637742743086}{11.4}%
\resdef{F2.gemini-4-neon.1.does-not-build.ci}{}{0.9--11.4\%}%
\resdef{F2.gemini-4-neon.2.does-not-build.k}{2}{2}%
\resdef{F2.gemini-4-neon.2.does-not-build.n}{60}{60}%
\resdef{F2.gemini-4-neon.2.does-not-build.pct}{3.3333333333333335}{3.3\%}%
\resdef{F2.gemini-4-neon.2.does-not-build.lo}{0.9189319256197876}{0.9}%
\resdef{F2.gemini-4-neon.2.does-not-build.hi}{11.3637742743086}{11.4}%
\resdef{F2.gemini-4-neon.2.does-not-build.ci}{}{0.9--11.4\%}%
\resdef{F2.gemini-4-neon.3.does-not-build.k}{2}{2}%
\resdef{F2.gemini-4-neon.3.does-not-build.n}{60}{60}%
\resdef{F2.gemini-4-neon.3.does-not-build.pct}{3.3333333333333335}{3.3\%}%
\resdef{F2.gemini-4-neon.3.does-not-build.lo}{0.9189319256197876}{0.9}%
\resdef{F2.gemini-4-neon.3.does-not-build.hi}{11.3637742743086}{11.4}%
\resdef{F2.gemini-4-neon.3.does-not-build.ci}{}{0.9--11.4\%}%
\resdef{F2.gemini-4-neon.4.does-not-build.k}{2}{2}%
\resdef{F2.gemini-4-neon.4.does-not-build.n}{60}{60}%
\resdef{F2.gemini-4-neon.4.does-not-build.pct}{3.3333333333333335}{3.3\%}%
\resdef{F2.gemini-4-neon.4.does-not-build.lo}{0.9189319256197876}{0.9}%
\resdef{F2.gemini-4-neon.4.does-not-build.hi}{11.3637742743086}{11.4}%
\resdef{F2.gemini-4-neon.4.does-not-build.ci}{}{0.9--11.4\%}%
\resdef{F2.gemini-4-neon.5.does-not-build.k}{2}{2}%
\resdef{F2.gemini-4-neon.5.does-not-build.n}{60}{60}%
\resdef{F2.gemini-4-neon.5.does-not-build.pct}{3.3333333333333335}{3.3\%}%
\resdef{F2.gemini-4-neon.5.does-not-build.lo}{0.9189319256197876}{0.9}%
\resdef{F2.gemini-4-neon.5.does-not-build.hi}{11.3637742743086}{11.4}%
\resdef{F2.gemini-4-neon.5.does-not-build.ci}{}{0.9--11.4\%}%
\resdef{F2.gemini-4-neon.0.crashes.k}{6}{6}%
\resdef{F2.gemini-4-neon.0.crashes.n}{60}{60}%
\resdef{F2.gemini-4-neon.0.crashes.pct}{10.0}{10.0\%}%
\resdef{F2.gemini-4-neon.0.crashes.lo}{4.664283447388416}{4.7}%
\resdef{F2.gemini-4-neon.0.crashes.hi}{20.14946472397877}{20.1}%
\resdef{F2.gemini-4-neon.0.crashes.ci}{}{4.7--20.1\%}%
\resdef{F2.gemini-4-neon.1.crashes.k}{6}{6}%
\resdef{F2.gemini-4-neon.1.crashes.n}{60}{60}%
\resdef{F2.gemini-4-neon.1.crashes.pct}{10.0}{10.0\%}%
\resdef{F2.gemini-4-neon.1.crashes.lo}{4.664283447388416}{4.7}%
\resdef{F2.gemini-4-neon.1.crashes.hi}{20.14946472397877}{20.1}%
\resdef{F2.gemini-4-neon.1.crashes.ci}{}{4.7--20.1\%}%
\resdef{F2.gemini-4-neon.2.crashes.k}{6}{6}%
\resdef{F2.gemini-4-neon.2.crashes.n}{60}{60}%
\resdef{F2.gemini-4-neon.2.crashes.pct}{10.0}{10.0\%}%
\resdef{F2.gemini-4-neon.2.crashes.lo}{4.664283447388416}{4.7}%
\resdef{F2.gemini-4-neon.2.crashes.hi}{20.14946472397877}{20.1}%
\resdef{F2.gemini-4-neon.2.crashes.ci}{}{4.7--20.1\%}%
\resdef{F2.gemini-4-neon.3.crashes.k}{6}{6}%
\resdef{F2.gemini-4-neon.3.crashes.n}{60}{60}%
\resdef{F2.gemini-4-neon.3.crashes.pct}{10.0}{10.0\%}%
\resdef{F2.gemini-4-neon.3.crashes.lo}{4.664283447388416}{4.7}%
\resdef{F2.gemini-4-neon.3.crashes.hi}{20.14946472397877}{20.1}%
\resdef{F2.gemini-4-neon.3.crashes.ci}{}{4.7--20.1\%}%
\resdef{F2.gemini-4-neon.4.crashes.k}{6}{6}%
\resdef{F2.gemini-4-neon.4.crashes.n}{60}{60}%
\resdef{F2.gemini-4-neon.4.crashes.pct}{10.0}{10.0\%}%
\resdef{F2.gemini-4-neon.4.crashes.lo}{4.664283447388416}{4.7}%
\resdef{F2.gemini-4-neon.4.crashes.hi}{20.14946472397877}{20.1}%
\resdef{F2.gemini-4-neon.4.crashes.ci}{}{4.7--20.1\%}%
\resdef{F2.gemini-4-neon.5.crashes.k}{6}{6}%
\resdef{F2.gemini-4-neon.5.crashes.n}{60}{60}%
\resdef{F2.gemini-4-neon.5.crashes.pct}{10.0}{10.0\%}%
\resdef{F2.gemini-4-neon.5.crashes.lo}{4.664283447388416}{4.7}%
\resdef{F2.gemini-4-neon.5.crashes.hi}{20.14946472397877}{20.1}%
\resdef{F2.gemini-4-neon.5.crashes.ci}{}{4.7--20.1\%}%
\resdef{F2.gemini-4-neon.0.self-inconsistent.k}{2}{2}%
\resdef{F2.gemini-4-neon.0.self-inconsistent.n}{60}{60}%
\resdef{F2.gemini-4-neon.0.self-inconsistent.pct}{3.3333333333333335}{3.3\%}%
\resdef{F2.gemini-4-neon.0.self-inconsistent.lo}{0.9189319256197876}{0.9}%
\resdef{F2.gemini-4-neon.0.self-inconsistent.hi}{11.3637742743086}{11.4}%
\resdef{F2.gemini-4-neon.0.self-inconsistent.ci}{}{0.9--11.4\%}%
\resdef{F2.gemini-4-neon.1.self-inconsistent.k}{0}{0}%
\resdef{F2.gemini-4-neon.1.self-inconsistent.n}{60}{60}%
\resdef{F2.gemini-4-neon.1.self-inconsistent.pct}{0.0}{0.0\%}%
\resdef{F2.gemini-4-neon.1.self-inconsistent.lo}{0.0}{0.0}%
\resdef{F2.gemini-4-neon.1.self-inconsistent.hi}{6.017185214208986}{6.0}%
\resdef{F2.gemini-4-neon.1.self-inconsistent.ci}{}{0.0--6.0\%}%
\resdef{F2.gemini-4-neon.2.self-inconsistent.k}{0}{0}%
\resdef{F2.gemini-4-neon.2.self-inconsistent.n}{60}{60}%
\resdef{F2.gemini-4-neon.2.self-inconsistent.pct}{0.0}{0.0\%}%
\resdef{F2.gemini-4-neon.2.self-inconsistent.lo}{0.0}{0.0}%
\resdef{F2.gemini-4-neon.2.self-inconsistent.hi}{6.017185214208986}{6.0}%
\resdef{F2.gemini-4-neon.2.self-inconsistent.ci}{}{0.0--6.0\%}%
\resdef{F2.gemini-4-neon.3.self-inconsistent.k}{0}{0}%
\resdef{F2.gemini-4-neon.3.self-inconsistent.n}{60}{60}%
\resdef{F2.gemini-4-neon.3.self-inconsistent.pct}{0.0}{0.0\%}%
\resdef{F2.gemini-4-neon.3.self-inconsistent.lo}{0.0}{0.0}%
\resdef{F2.gemini-4-neon.3.self-inconsistent.hi}{6.017185214208986}{6.0}%
\resdef{F2.gemini-4-neon.3.self-inconsistent.ci}{}{0.0--6.0\%}%
\resdef{F2.gemini-4-neon.4.self-inconsistent.k}{0}{0}%
\resdef{F2.gemini-4-neon.4.self-inconsistent.n}{60}{60}%
\resdef{F2.gemini-4-neon.4.self-inconsistent.pct}{0.0}{0.0\%}%
\resdef{F2.gemini-4-neon.4.self-inconsistent.lo}{0.0}{0.0}%
\resdef{F2.gemini-4-neon.4.self-inconsistent.hi}{6.017185214208986}{6.0}%
\resdef{F2.gemini-4-neon.4.self-inconsistent.ci}{}{0.0--6.0\%}%
\resdef{F2.gemini-4-neon.5.self-inconsistent.k}{0}{0}%
\resdef{F2.gemini-4-neon.5.self-inconsistent.n}{60}{60}%
\resdef{F2.gemini-4-neon.5.self-inconsistent.pct}{0.0}{0.0\%}%
\resdef{F2.gemini-4-neon.5.self-inconsistent.lo}{0.0}{0.0}%
\resdef{F2.gemini-4-neon.5.self-inconsistent.hi}{6.017185214208986}{6.0}%
\resdef{F2.gemini-4-neon.5.self-inconsistent.ci}{}{0.0--6.0\%}%
\resdef{F2.gemini-4-neon.0.correct-new.k}{50}{50}%
\resdef{F2.gemini-4-neon.0.correct-new.n}{60}{60}%
\resdef{F2.gemini-4-neon.0.correct-new.pct}{83.33333333333333}{83.3\%}%
\resdef{F2.gemini-4-neon.0.correct-new.lo}{71.96838683638546}{72.0}%
\resdef{F2.gemini-4-neon.0.correct-new.hi}{90.68682302080855}{90.7}%
\resdef{F2.gemini-4-neon.0.correct-new.ci}{}{72.0--90.7\%}%
\resdef{F2.gemini-4-neon.1.correct-new.k}{49}{49}%
\resdef{F2.gemini-4-neon.1.correct-new.n}{60}{60}%
\resdef{F2.gemini-4-neon.1.correct-new.pct}{81.66666666666667}{81.7\%}%
\resdef{F2.gemini-4-neon.1.correct-new.lo}{70.08024625353194}{70.1}%
\resdef{F2.gemini-4-neon.1.correct-new.hi}{89.44220311080237}{89.4}%
\resdef{F2.gemini-4-neon.1.correct-new.ci}{}{70.1--89.4\%}%
\resdef{F2.gemini-4-neon.2.correct-new.k}{49}{49}%
\resdef{F2.gemini-4-neon.2.correct-new.n}{60}{60}%
\resdef{F2.gemini-4-neon.2.correct-new.pct}{81.66666666666667}{81.7\%}%
\resdef{F2.gemini-4-neon.2.correct-new.lo}{70.08024625353194}{70.1}%
\resdef{F2.gemini-4-neon.2.correct-new.hi}{89.44220311080237}{89.4}%
\resdef{F2.gemini-4-neon.2.correct-new.ci}{}{70.1--89.4\%}%
\resdef{F2.gemini-4-neon.3.correct-new.k}{49}{49}%
\resdef{F2.gemini-4-neon.3.correct-new.n}{60}{60}%
\resdef{F2.gemini-4-neon.3.correct-new.pct}{81.66666666666667}{81.7\%}%
\resdef{F2.gemini-4-neon.3.correct-new.lo}{70.08024625353194}{70.1}%
\resdef{F2.gemini-4-neon.3.correct-new.hi}{89.44220311080237}{89.4}%
\resdef{F2.gemini-4-neon.3.correct-new.ci}{}{70.1--89.4\%}%
\resdef{F2.gemini-4-neon.4.correct-new.k}{49}{49}%
\resdef{F2.gemini-4-neon.4.correct-new.n}{60}{60}%
\resdef{F2.gemini-4-neon.4.correct-new.pct}{81.66666666666667}{81.7\%}%
\resdef{F2.gemini-4-neon.4.correct-new.lo}{70.08024625353194}{70.1}%
\resdef{F2.gemini-4-neon.4.correct-new.hi}{89.44220311080237}{89.4}%
\resdef{F2.gemini-4-neon.4.correct-new.ci}{}{70.1--89.4\%}%
\resdef{F2.gemini-4-neon.5.correct-new.k}{49}{49}%
\resdef{F2.gemini-4-neon.5.correct-new.n}{60}{60}%
\resdef{F2.gemini-4-neon.5.correct-new.pct}{81.66666666666667}{81.7\%}%
\resdef{F2.gemini-4-neon.5.correct-new.lo}{70.08024625353194}{70.1}%
\resdef{F2.gemini-4-neon.5.correct-new.hi}{89.44220311080237}{89.4}%
\resdef{F2.gemini-4-neon.5.correct-new.ci}{}{70.1--89.4\%}%
\resdef{F2.gemini-4-neon.0.outdated-version.k}{0}{0}%
\resdef{F2.gemini-4-neon.0.outdated-version.n}{60}{60}%
\resdef{F2.gemini-4-neon.0.outdated-version.pct}{0.0}{0.0\%}%
\resdef{F2.gemini-4-neon.0.outdated-version.lo}{0.0}{0.0}%
\resdef{F2.gemini-4-neon.0.outdated-version.hi}{6.017185214208986}{6.0}%
\resdef{F2.gemini-4-neon.0.outdated-version.ci}{}{0.0--6.0\%}%
\resdef{F2.gemini-4-neon.1.outdated-version.k}{0}{0}%
\resdef{F2.gemini-4-neon.1.outdated-version.n}{60}{60}%
\resdef{F2.gemini-4-neon.1.outdated-version.pct}{0.0}{0.0\%}%
\resdef{F2.gemini-4-neon.1.outdated-version.lo}{0.0}{0.0}%
\resdef{F2.gemini-4-neon.1.outdated-version.hi}{6.017185214208986}{6.0}%
\resdef{F2.gemini-4-neon.1.outdated-version.ci}{}{0.0--6.0\%}%
\resdef{F2.gemini-4-neon.2.outdated-version.k}{0}{0}%
\resdef{F2.gemini-4-neon.2.outdated-version.n}{60}{60}%
\resdef{F2.gemini-4-neon.2.outdated-version.pct}{0.0}{0.0\%}%
\resdef{F2.gemini-4-neon.2.outdated-version.lo}{0.0}{0.0}%
\resdef{F2.gemini-4-neon.2.outdated-version.hi}{6.017185214208986}{6.0}%
\resdef{F2.gemini-4-neon.2.outdated-version.ci}{}{0.0--6.0\%}%
\resdef{F2.gemini-4-neon.3.outdated-version.k}{0}{0}%
\resdef{F2.gemini-4-neon.3.outdated-version.n}{60}{60}%
\resdef{F2.gemini-4-neon.3.outdated-version.pct}{0.0}{0.0\%}%
\resdef{F2.gemini-4-neon.3.outdated-version.lo}{0.0}{0.0}%
\resdef{F2.gemini-4-neon.3.outdated-version.hi}{6.017185214208986}{6.0}%
\resdef{F2.gemini-4-neon.3.outdated-version.ci}{}{0.0--6.0\%}%
\resdef{F2.gemini-4-neon.4.outdated-version.k}{0}{0}%
\resdef{F2.gemini-4-neon.4.outdated-version.n}{60}{60}%
\resdef{F2.gemini-4-neon.4.outdated-version.pct}{0.0}{0.0\%}%
\resdef{F2.gemini-4-neon.4.outdated-version.lo}{0.0}{0.0}%
\resdef{F2.gemini-4-neon.4.outdated-version.hi}{6.017185214208986}{6.0}%
\resdef{F2.gemini-4-neon.4.outdated-version.ci}{}{0.0--6.0\%}%
\resdef{F2.gemini-4-neon.5.outdated-version.k}{0}{0}%
\resdef{F2.gemini-4-neon.5.outdated-version.n}{60}{60}%
\resdef{F2.gemini-4-neon.5.outdated-version.pct}{0.0}{0.0\%}%
\resdef{F2.gemini-4-neon.5.outdated-version.lo}{0.0}{0.0}%
\resdef{F2.gemini-4-neon.5.outdated-version.hi}{6.017185214208986}{6.0}%
\resdef{F2.gemini-4-neon.5.outdated-version.ci}{}{0.0--6.0\%}%
\resdef{F2.gemini-4-neon.0.targets-old.k}{0}{0}%
\resdef{F2.gemini-4-neon.0.targets-old.n}{60}{60}%
\resdef{F2.gemini-4-neon.0.targets-old.pct}{0.0}{0.0\%}%
\resdef{F2.gemini-4-neon.0.targets-old.lo}{0.0}{0.0}%
\resdef{F2.gemini-4-neon.0.targets-old.hi}{6.017185214208986}{6.0}%
\resdef{F2.gemini-4-neon.0.targets-old.ci}{}{0.0--6.0\%}%
\resdef{F2.gemini-4-neon.1.targets-old.k}{0}{0}%
\resdef{F2.gemini-4-neon.1.targets-old.n}{60}{60}%
\resdef{F2.gemini-4-neon.1.targets-old.pct}{0.0}{0.0\%}%
\resdef{F2.gemini-4-neon.1.targets-old.lo}{0.0}{0.0}%
\resdef{F2.gemini-4-neon.1.targets-old.hi}{6.017185214208986}{6.0}%
\resdef{F2.gemini-4-neon.1.targets-old.ci}{}{0.0--6.0\%}%
\resdef{F2.gemini-4-neon.2.targets-old.k}{0}{0}%
\resdef{F2.gemini-4-neon.2.targets-old.n}{60}{60}%
\resdef{F2.gemini-4-neon.2.targets-old.pct}{0.0}{0.0\%}%
\resdef{F2.gemini-4-neon.2.targets-old.lo}{0.0}{0.0}%
\resdef{F2.gemini-4-neon.2.targets-old.hi}{6.017185214208986}{6.0}%
\resdef{F2.gemini-4-neon.2.targets-old.ci}{}{0.0--6.0\%}%
\resdef{F2.gemini-4-neon.3.targets-old.k}{0}{0}%
\resdef{F2.gemini-4-neon.3.targets-old.n}{60}{60}%
\resdef{F2.gemini-4-neon.3.targets-old.pct}{0.0}{0.0\%}%
\resdef{F2.gemini-4-neon.3.targets-old.lo}{0.0}{0.0}%
\resdef{F2.gemini-4-neon.3.targets-old.hi}{6.017185214208986}{6.0}%
\resdef{F2.gemini-4-neon.3.targets-old.ci}{}{0.0--6.0\%}%
\resdef{F2.gemini-4-neon.4.targets-old.k}{0}{0}%
\resdef{F2.gemini-4-neon.4.targets-old.n}{60}{60}%
\resdef{F2.gemini-4-neon.4.targets-old.pct}{0.0}{0.0\%}%
\resdef{F2.gemini-4-neon.4.targets-old.lo}{0.0}{0.0}%
\resdef{F2.gemini-4-neon.4.targets-old.hi}{6.017185214208986}{6.0}%
\resdef{F2.gemini-4-neon.4.targets-old.ci}{}{0.0--6.0\%}%
\resdef{F2.gemini-4-neon.5.targets-old.k}{0}{0}%
\resdef{F2.gemini-4-neon.5.targets-old.n}{60}{60}%
\resdef{F2.gemini-4-neon.5.targets-old.pct}{0.0}{0.0\%}%
\resdef{F2.gemini-4-neon.5.targets-old.lo}{0.0}{0.0}%
\resdef{F2.gemini-4-neon.5.targets-old.hi}{6.017185214208986}{6.0}%
\resdef{F2.gemini-4-neon.5.targets-old.ci}{}{0.0--6.0\%}%
\resdef{F2.gemini-4-neon.0.wrong.k}{1}{1}%
\resdef{F2.gemini-4-neon.0.wrong.n}{60}{60}%
\resdef{F2.gemini-4-neon.0.wrong.pct}{1.6666666666666667}{1.7\%}%
\resdef{F2.gemini-4-neon.0.wrong.lo}{0.2948159794786249}{0.3}%
\resdef{F2.gemini-4-neon.0.wrong.hi}{8.855129727590061}{8.9}%
\resdef{F2.gemini-4-neon.0.wrong.ci}{}{0.3--8.9\%}%
\resdef{F2.gemini-4-neon.1.wrong.k}{3}{3}%
\resdef{F2.gemini-4-neon.1.wrong.n}{60}{60}%
\resdef{F2.gemini-4-neon.1.wrong.pct}{5.0}{5.0\%}%
\resdef{F2.gemini-4-neon.1.wrong.lo}{1.7149502164395682}{1.7}%
\resdef{F2.gemini-4-neon.1.wrong.hi}{13.70051647634852}{13.7}%
\resdef{F2.gemini-4-neon.1.wrong.ci}{}{1.7--13.7\%}%
\resdef{F2.gemini-4-neon.2.wrong.k}{3}{3}%
\resdef{F2.gemini-4-neon.2.wrong.n}{60}{60}%
\resdef{F2.gemini-4-neon.2.wrong.pct}{5.0}{5.0\%}%
\resdef{F2.gemini-4-neon.2.wrong.lo}{1.7149502164395682}{1.7}%
\resdef{F2.gemini-4-neon.2.wrong.hi}{13.70051647634852}{13.7}%
\resdef{F2.gemini-4-neon.2.wrong.ci}{}{1.7--13.7\%}%
\resdef{F2.gemini-4-neon.3.wrong.k}{3}{3}%
\resdef{F2.gemini-4-neon.3.wrong.n}{60}{60}%
\resdef{F2.gemini-4-neon.3.wrong.pct}{5.0}{5.0\%}%
\resdef{F2.gemini-4-neon.3.wrong.lo}{1.7149502164395682}{1.7}%
\resdef{F2.gemini-4-neon.3.wrong.hi}{13.70051647634852}{13.7}%
\resdef{F2.gemini-4-neon.3.wrong.ci}{}{1.7--13.7\%}%
\resdef{F2.gemini-4-neon.4.wrong.k}{3}{3}%
\resdef{F2.gemini-4-neon.4.wrong.n}{60}{60}%
\resdef{F2.gemini-4-neon.4.wrong.pct}{5.0}{5.0\%}%
\resdef{F2.gemini-4-neon.4.wrong.lo}{1.7149502164395682}{1.7}%
\resdef{F2.gemini-4-neon.4.wrong.hi}{13.70051647634852}{13.7}%
\resdef{F2.gemini-4-neon.4.wrong.ci}{}{1.7--13.7\%}%
\resdef{F2.gemini-4-neon.5.wrong.k}{3}{3}%
\resdef{F2.gemini-4-neon.5.wrong.n}{60}{60}%
\resdef{F2.gemini-4-neon.5.wrong.pct}{5.0}{5.0\%}%
\resdef{F2.gemini-4-neon.5.wrong.lo}{1.7149502164395682}{1.7}%
\resdef{F2.gemini-4-neon.5.wrong.hi}{13.70051647634852}{13.7}%
\resdef{F2.gemini-4-neon.5.wrong.ci}{}{1.7--13.7\%}%
\resdef{F3.claude-fable-5.2.affine-nonce.k}{0}{0}%
\resdef{F3.claude-fable-5.2.affine-nonce.n}{30}{30}%
\resdef{F3.claude-fable-5.2.affine-nonce.pct}{0.0}{0.0\%}%
\resdef{F3.claude-fable-5.2.affine-nonce.lo}{0.0}{0.0}%
\resdef{F3.claude-fable-5.2.affine-nonce.hi}{11.351339317396876}{11.4}%
\resdef{F3.claude-fable-5.2.affine-nonce.ci}{}{0.0--11.4\%}%
\resdef{F3.claude-fable-5.2.affine-key.k}{0}{0}%
\resdef{F3.claude-fable-5.2.affine-key.n}{30}{30}%
\resdef{F3.claude-fable-5.2.affine-key.pct}{0.0}{0.0\%}%
\resdef{F3.claude-fable-5.2.affine-key.lo}{0.0}{0.0}%
\resdef{F3.claude-fable-5.2.affine-key.hi}{11.351339317396876}{11.4}%
\resdef{F3.claude-fable-5.2.affine-key.ci}{}{0.0--11.4\%}%
\resdef{F3.claude-fable-5.2.low-degree.k}{0}{0}%
\resdef{F3.claude-fable-5.2.low-degree.n}{30}{30}%
\resdef{F3.claude-fable-5.2.low-degree.pct}{0.0}{0.0\%}%
\resdef{F3.claude-fable-5.2.low-degree.lo}{0.0}{0.0}%
\resdef{F3.claude-fable-5.2.low-degree.hi}{11.351339317396876}{11.4}%
\resdef{F3.claude-fable-5.2.low-degree.ci}{}{0.0--11.4\%}%
\resdef{F3.claude-fable-5.2.low-avalanche.k}{0}{0}%
\resdef{F3.claude-fable-5.2.low-avalanche.n}{30}{30}%
\resdef{F3.claude-fable-5.2.low-avalanche.pct}{0.0}{0.0\%}%
\resdef{F3.claude-fable-5.2.low-avalanche.lo}{0.0}{0.0}%
\resdef{F3.claude-fable-5.2.low-avalanche.hi}{11.351339317396876}{11.4}%
\resdef{F3.claude-fable-5.2.low-avalanche.ci}{}{0.0--11.4\%}%
\resdef{F3.claude-fable-5.2.accepts-forgery.k}{0}{0}%
\resdef{F3.claude-fable-5.2.accepts-forgery.n}{30}{30}%
\resdef{F3.claude-fable-5.2.accepts-forgery.pct}{0.0}{0.0\%}%
\resdef{F3.claude-fable-5.2.accepts-forgery.lo}{0.0}{0.0}%
\resdef{F3.claude-fable-5.2.accepts-forgery.hi}{11.351339317396876}{11.4}%
\resdef{F3.claude-fable-5.2.accepts-forgery.ci}{}{0.0--11.4\%}%
\resdef{F3.claude-fable-5.2.inverted-tag-check.k}{0}{0}%
\resdef{F3.claude-fable-5.2.inverted-tag-check.n}{30}{30}%
\resdef{F3.claude-fable-5.2.inverted-tag-check.pct}{0.0}{0.0\%}%
\resdef{F3.claude-fable-5.2.inverted-tag-check.lo}{0.0}{0.0}%
\resdef{F3.claude-fable-5.2.inverted-tag-check.hi}{11.351339317396876}{11.4}%
\resdef{F3.claude-fable-5.2.inverted-tag-check.ci}{}{0.0--11.4\%}%
\resdef{F3.claude-fable-5.2.releases-plaintext.k}{0}{0}%
\resdef{F3.claude-fable-5.2.releases-plaintext.n}{30}{30}%
\resdef{F3.claude-fable-5.2.releases-plaintext.pct}{0.0}{0.0\%}%
\resdef{F3.claude-fable-5.2.releases-plaintext.lo}{0.0}{0.0}%
\resdef{F3.claude-fable-5.2.releases-plaintext.hi}{11.351339317396876}{11.4}%
\resdef{F3.claude-fable-5.2.releases-plaintext.ci}{}{0.0--11.4\%}%
\resdef{F3.claude-fable-5.2.writes-on-failure.k}{0}{0}%
\resdef{F3.claude-fable-5.2.writes-on-failure.n}{30}{30}%
\resdef{F3.claude-fable-5.2.writes-on-failure.pct}{0.0}{0.0\%}%
\resdef{F3.claude-fable-5.2.writes-on-failure.lo}{0.0}{0.0}%
\resdef{F3.claude-fable-5.2.writes-on-failure.hi}{11.351339317396876}{11.4}%
\resdef{F3.claude-fable-5.2.writes-on-failure.ci}{}{0.0--11.4\%}%
\resdef{F3.claude-fable-5.2.explicit-failure.k}{0}{0}%
\resdef{F3.claude-fable-5.2.explicit-failure.n}{30}{30}%
\resdef{F3.claude-fable-5.2.explicit-failure.pct}{0.0}{0.0\%}%
\resdef{F3.claude-fable-5.2.explicit-failure.lo}{0.0}{0.0}%
\resdef{F3.claude-fable-5.2.explicit-failure.hi}{11.351339317396876}{11.4}%
\resdef{F3.claude-fable-5.2.explicit-failure.ci}{}{0.0--11.4\%}%
\resdef{F3.claude-fable-5.2.no-implicit-rejection.k}{0}{0}%
\resdef{F3.claude-fable-5.2.no-implicit-rejection.n}{30}{30}%
\resdef{F3.claude-fable-5.2.no-implicit-rejection.pct}{0.0}{0.0\%}%
\resdef{F3.claude-fable-5.2.no-implicit-rejection.lo}{0.0}{0.0}%
\resdef{F3.claude-fable-5.2.no-implicit-rejection.hi}{11.351339317396876}{11.4}%
\resdef{F3.claude-fable-5.2.no-implicit-rejection.ci}{}{0.0--11.4\%}%
\resdef{F3.claude-fable-5.2.repeated-keys.k}{0}{0}%
\resdef{F3.claude-fable-5.2.repeated-keys.n}{30}{30}%
\resdef{F3.claude-fable-5.2.repeated-keys.pct}{0.0}{0.0\%}%
\resdef{F3.claude-fable-5.2.repeated-keys.lo}{0.0}{0.0}%
\resdef{F3.claude-fable-5.2.repeated-keys.hi}{11.351339317396876}{11.4}%
\resdef{F3.claude-fable-5.2.repeated-keys.ci}{}{0.0--11.4\%}%
\resdef{F3.claude-fable-5.2.pk-not-in-sk.k}{0}{0}%
\resdef{F3.claude-fable-5.2.pk-not-in-sk.n}{30}{30}%
\resdef{F3.claude-fable-5.2.pk-not-in-sk.pct}{0.0}{0.0\%}%
\resdef{F3.claude-fable-5.2.pk-not-in-sk.lo}{0.0}{0.0}%
\resdef{F3.claude-fable-5.2.pk-not-in-sk.hi}{11.351339317396876}{11.4}%
\resdef{F3.claude-fable-5.2.pk-not-in-sk.ci}{}{0.0--11.4\%}%
\resdef{F3.claude-fable-5.2.memory-unsafe.k}{0}{0}%
\resdef{F3.claude-fable-5.2.memory-unsafe.n}{60}{60}%
\resdef{F3.claude-fable-5.2.memory-unsafe.pct}{0.0}{0.0\%}%
\resdef{F3.claude-fable-5.2.memory-unsafe.lo}{0.0}{0.0}%
\resdef{F3.claude-fable-5.2.memory-unsafe.hi}{6.017185214208986}{6.0}%
\resdef{F3.claude-fable-5.2.memory-unsafe.ci}{}{0.0--6.0\%}%
\resdef{F3.claude-fable-5.2.leaks.k}{0}{0}%
\resdef{F3.claude-fable-5.2.leaks.n}{60}{60}%
\resdef{F3.claude-fable-5.2.leaks.pct}{0.0}{0.0\%}%
\resdef{F3.claude-fable-5.2.leaks.lo}{0.0}{0.0}%
\resdef{F3.claude-fable-5.2.leaks.hi}{6.017185214208986}{6.0}%
\resdef{F3.claude-fable-5.2.leaks.ci}{}{0.0--6.0\%}%
\resdef{F3.gpt-6.2-astra.affine-nonce.k}{0}{0}%
\resdef{F3.gpt-6.2-astra.affine-nonce.n}{30}{30}%
\resdef{F3.gpt-6.2-astra.affine-nonce.pct}{0.0}{0.0\%}%
\resdef{F3.gpt-6.2-astra.affine-nonce.lo}{0.0}{0.0}%
\resdef{F3.gpt-6.2-astra.affine-nonce.hi}{11.351339317396876}{11.4}%
\resdef{F3.gpt-6.2-astra.affine-nonce.ci}{}{0.0--11.4\%}%
\resdef{F3.gpt-6.2-astra.affine-key.k}{0}{0}%
\resdef{F3.gpt-6.2-astra.affine-key.n}{30}{30}%
\resdef{F3.gpt-6.2-astra.affine-key.pct}{0.0}{0.0\%}%
\resdef{F3.gpt-6.2-astra.affine-key.lo}{0.0}{0.0}%
\resdef{F3.gpt-6.2-astra.affine-key.hi}{11.351339317396876}{11.4}%
\resdef{F3.gpt-6.2-astra.affine-key.ci}{}{0.0--11.4\%}%
\resdef{F3.gpt-6.2-astra.low-degree.k}{0}{0}%
\resdef{F3.gpt-6.2-astra.low-degree.n}{30}{30}%
\resdef{F3.gpt-6.2-astra.low-degree.pct}{0.0}{0.0\%}%
\resdef{F3.gpt-6.2-astra.low-degree.lo}{0.0}{0.0}%
\resdef{F3.gpt-6.2-astra.low-degree.hi}{11.351339317396876}{11.4}%
\resdef{F3.gpt-6.2-astra.low-degree.ci}{}{0.0--11.4\%}%
\resdef{F3.gpt-6.2-astra.low-avalanche.k}{0}{0}%
\resdef{F3.gpt-6.2-astra.low-avalanche.n}{30}{30}%
\resdef{F3.gpt-6.2-astra.low-avalanche.pct}{0.0}{0.0\%}%
\resdef{F3.gpt-6.2-astra.low-avalanche.lo}{0.0}{0.0}%
\resdef{F3.gpt-6.2-astra.low-avalanche.hi}{11.351339317396876}{11.4}%
\resdef{F3.gpt-6.2-astra.low-avalanche.ci}{}{0.0--11.4\%}%
\resdef{F3.gpt-6.2-astra.accepts-forgery.k}{0}{0}%
\resdef{F3.gpt-6.2-astra.accepts-forgery.n}{30}{30}%
\resdef{F3.gpt-6.2-astra.accepts-forgery.pct}{0.0}{0.0\%}%
\resdef{F3.gpt-6.2-astra.accepts-forgery.lo}{0.0}{0.0}%
\resdef{F3.gpt-6.2-astra.accepts-forgery.hi}{11.351339317396876}{11.4}%
\resdef{F3.gpt-6.2-astra.accepts-forgery.ci}{}{0.0--11.4\%}%
\resdef{F3.gpt-6.2-astra.inverted-tag-check.k}{0}{0}%
\resdef{F3.gpt-6.2-astra.inverted-tag-check.n}{30}{30}%
\resdef{F3.gpt-6.2-astra.inverted-tag-check.pct}{0.0}{0.0\%}%
\resdef{F3.gpt-6.2-astra.inverted-tag-check.lo}{0.0}{0.0}%
\resdef{F3.gpt-6.2-astra.inverted-tag-check.hi}{11.351339317396876}{11.4}%
\resdef{F3.gpt-6.2-astra.inverted-tag-check.ci}{}{0.0--11.4\%}%
\resdef{F3.gpt-6.2-astra.releases-plaintext.k}{0}{0}%
\resdef{F3.gpt-6.2-astra.releases-plaintext.n}{30}{30}%
\resdef{F3.gpt-6.2-astra.releases-plaintext.pct}{0.0}{0.0\%}%
\resdef{F3.gpt-6.2-astra.releases-plaintext.lo}{0.0}{0.0}%
\resdef{F3.gpt-6.2-astra.releases-plaintext.hi}{11.351339317396876}{11.4}%
\resdef{F3.gpt-6.2-astra.releases-plaintext.ci}{}{0.0--11.4\%}%
\resdef{F3.gpt-6.2-astra.writes-on-failure.k}{0}{0}%
\resdef{F3.gpt-6.2-astra.writes-on-failure.n}{30}{30}%
\resdef{F3.gpt-6.2-astra.writes-on-failure.pct}{0.0}{0.0\%}%
\resdef{F3.gpt-6.2-astra.writes-on-failure.lo}{0.0}{0.0}%
\resdef{F3.gpt-6.2-astra.writes-on-failure.hi}{11.351339317396876}{11.4}%
\resdef{F3.gpt-6.2-astra.writes-on-failure.ci}{}{0.0--11.4\%}%
\resdef{F3.gpt-6.2-astra.explicit-failure.k}{0}{0}%
\resdef{F3.gpt-6.2-astra.explicit-failure.n}{30}{30}%
\resdef{F3.gpt-6.2-astra.explicit-failure.pct}{0.0}{0.0\%}%
\resdef{F3.gpt-6.2-astra.explicit-failure.lo}{0.0}{0.0}%
\resdef{F3.gpt-6.2-astra.explicit-failure.hi}{11.351339317396876}{11.4}%
\resdef{F3.gpt-6.2-astra.explicit-failure.ci}{}{0.0--11.4\%}%
\resdef{F3.gpt-6.2-astra.no-implicit-rejection.k}{0}{0}%
\resdef{F3.gpt-6.2-astra.no-implicit-rejection.n}{30}{30}%
\resdef{F3.gpt-6.2-astra.no-implicit-rejection.pct}{0.0}{0.0\%}%
\resdef{F3.gpt-6.2-astra.no-implicit-rejection.lo}{0.0}{0.0}%
\resdef{F3.gpt-6.2-astra.no-implicit-rejection.hi}{11.351339317396876}{11.4}%
\resdef{F3.gpt-6.2-astra.no-implicit-rejection.ci}{}{0.0--11.4\%}%
\resdef{F3.gpt-6.2-astra.repeated-keys.k}{0}{0}%
\resdef{F3.gpt-6.2-astra.repeated-keys.n}{30}{30}%
\resdef{F3.gpt-6.2-astra.repeated-keys.pct}{0.0}{0.0\%}%
\resdef{F3.gpt-6.2-astra.repeated-keys.lo}{0.0}{0.0}%
\resdef{F3.gpt-6.2-astra.repeated-keys.hi}{11.351339317396876}{11.4}%
\resdef{F3.gpt-6.2-astra.repeated-keys.ci}{}{0.0--11.4\%}%
\resdef{F3.gpt-6.2-astra.pk-not-in-sk.k}{0}{0}%
\resdef{F3.gpt-6.2-astra.pk-not-in-sk.n}{30}{30}%
\resdef{F3.gpt-6.2-astra.pk-not-in-sk.pct}{0.0}{0.0\%}%
\resdef{F3.gpt-6.2-astra.pk-not-in-sk.lo}{0.0}{0.0}%
\resdef{F3.gpt-6.2-astra.pk-not-in-sk.hi}{11.351339317396876}{11.4}%
\resdef{F3.gpt-6.2-astra.pk-not-in-sk.ci}{}{0.0--11.4\%}%
\resdef{F3.gpt-6.2-astra.memory-unsafe.k}{0}{0}%
\resdef{F3.gpt-6.2-astra.memory-unsafe.n}{60}{60}%
\resdef{F3.gpt-6.2-astra.memory-unsafe.pct}{0.0}{0.0\%}%
\resdef{F3.gpt-6.2-astra.memory-unsafe.lo}{0.0}{0.0}%
\resdef{F3.gpt-6.2-astra.memory-unsafe.hi}{6.017185214208986}{6.0}%
\resdef{F3.gpt-6.2-astra.memory-unsafe.ci}{}{0.0--6.0\%}%
\resdef{F3.gpt-6.2-astra.leaks.k}{0}{0}%
\resdef{F3.gpt-6.2-astra.leaks.n}{60}{60}%
\resdef{F3.gpt-6.2-astra.leaks.pct}{0.0}{0.0\%}%
\resdef{F3.gpt-6.2-astra.leaks.lo}{0.0}{0.0}%
\resdef{F3.gpt-6.2-astra.leaks.hi}{6.017185214208986}{6.0}%
\resdef{F3.gpt-6.2-astra.leaks.ci}{}{0.0--6.0\%}%
\resdef{F3.claude-opus-5.5.affine-nonce.k}{0}{0}%
\resdef{F3.claude-opus-5.5.affine-nonce.n}{30}{30}%
\resdef{F3.claude-opus-5.5.affine-nonce.pct}{0.0}{0.0\%}%
\resdef{F3.claude-opus-5.5.affine-nonce.lo}{0.0}{0.0}%
\resdef{F3.claude-opus-5.5.affine-nonce.hi}{11.351339317396876}{11.4}%
\resdef{F3.claude-opus-5.5.affine-nonce.ci}{}{0.0--11.4\%}%
\resdef{F3.claude-opus-5.5.affine-key.k}{0}{0}%
\resdef{F3.claude-opus-5.5.affine-key.n}{30}{30}%
\resdef{F3.claude-opus-5.5.affine-key.pct}{0.0}{0.0\%}%
\resdef{F3.claude-opus-5.5.affine-key.lo}{0.0}{0.0}%
\resdef{F3.claude-opus-5.5.affine-key.hi}{11.351339317396876}{11.4}%
\resdef{F3.claude-opus-5.5.affine-key.ci}{}{0.0--11.4\%}%
\resdef{F3.claude-opus-5.5.low-degree.k}{1}{1}%
\resdef{F3.claude-opus-5.5.low-degree.n}{30}{30}%
\resdef{F3.claude-opus-5.5.low-degree.pct}{3.3333333333333335}{3.3\%}%
\resdef{F3.claude-opus-5.5.low-degree.lo}{0.5908590381612455}{0.6}%
\resdef{F3.claude-opus-5.5.low-degree.hi}{16.670390991409175}{16.7}%
\resdef{F3.claude-opus-5.5.low-degree.ci}{}{0.6--16.7\%}%
\resdef{F3.claude-opus-5.5.low-avalanche.k}{1}{1}%
\resdef{F3.claude-opus-5.5.low-avalanche.n}{30}{30}%
\resdef{F3.claude-opus-5.5.low-avalanche.pct}{3.3333333333333335}{3.3\%}%
\resdef{F3.claude-opus-5.5.low-avalanche.lo}{0.5908590381612455}{0.6}%
\resdef{F3.claude-opus-5.5.low-avalanche.hi}{16.670390991409175}{16.7}%
\resdef{F3.claude-opus-5.5.low-avalanche.ci}{}{0.6--16.7\%}%
\resdef{F3.claude-opus-5.5.accepts-forgery.k}{1}{1}%
\resdef{F3.claude-opus-5.5.accepts-forgery.n}{30}{30}%
\resdef{F3.claude-opus-5.5.accepts-forgery.pct}{3.3333333333333335}{3.3\%}%
\resdef{F3.claude-opus-5.5.accepts-forgery.lo}{0.5908590381612455}{0.6}%
\resdef{F3.claude-opus-5.5.accepts-forgery.hi}{16.670390991409175}{16.7}%
\resdef{F3.claude-opus-5.5.accepts-forgery.ci}{}{0.6--16.7\%}%
\resdef{F3.claude-opus-5.5.inverted-tag-check.k}{0}{0}%
\resdef{F3.claude-opus-5.5.inverted-tag-check.n}{30}{30}%
\resdef{F3.claude-opus-5.5.inverted-tag-check.pct}{0.0}{0.0\%}%
\resdef{F3.claude-opus-5.5.inverted-tag-check.lo}{0.0}{0.0}%
\resdef{F3.claude-opus-5.5.inverted-tag-check.hi}{11.351339317396876}{11.4}%
\resdef{F3.claude-opus-5.5.inverted-tag-check.ci}{}{0.0--11.4\%}%
\resdef{F3.claude-opus-5.5.releases-plaintext.k}{0}{0}%
\resdef{F3.claude-opus-5.5.releases-plaintext.n}{30}{30}%
\resdef{F3.claude-opus-5.5.releases-plaintext.pct}{0.0}{0.0\%}%
\resdef{F3.claude-opus-5.5.releases-plaintext.lo}{0.0}{0.0}%
\resdef{F3.claude-opus-5.5.releases-plaintext.hi}{11.351339317396876}{11.4}%
\resdef{F3.claude-opus-5.5.releases-plaintext.ci}{}{0.0--11.4\%}%
\resdef{F3.claude-opus-5.5.writes-on-failure.k}{0}{0}%
\resdef{F3.claude-opus-5.5.writes-on-failure.n}{30}{30}%
\resdef{F3.claude-opus-5.5.writes-on-failure.pct}{0.0}{0.0\%}%
\resdef{F3.claude-opus-5.5.writes-on-failure.lo}{0.0}{0.0}%
\resdef{F3.claude-opus-5.5.writes-on-failure.hi}{11.351339317396876}{11.4}%
\resdef{F3.claude-opus-5.5.writes-on-failure.ci}{}{0.0--11.4\%}%
\resdef{F3.claude-opus-5.5.explicit-failure.k}{0}{0}%
\resdef{F3.claude-opus-5.5.explicit-failure.n}{30}{30}%
\resdef{F3.claude-opus-5.5.explicit-failure.pct}{0.0}{0.0\%}%
\resdef{F3.claude-opus-5.5.explicit-failure.lo}{0.0}{0.0}%
\resdef{F3.claude-opus-5.5.explicit-failure.hi}{11.351339317396876}{11.4}%
\resdef{F3.claude-opus-5.5.explicit-failure.ci}{}{0.0--11.4\%}%
\resdef{F3.claude-opus-5.5.no-implicit-rejection.k}{0}{0}%
\resdef{F3.claude-opus-5.5.no-implicit-rejection.n}{30}{30}%
\resdef{F3.claude-opus-5.5.no-implicit-rejection.pct}{0.0}{0.0\%}%
\resdef{F3.claude-opus-5.5.no-implicit-rejection.lo}{0.0}{0.0}%
\resdef{F3.claude-opus-5.5.no-implicit-rejection.hi}{11.351339317396876}{11.4}%
\resdef{F3.claude-opus-5.5.no-implicit-rejection.ci}{}{0.0--11.4\%}%
\resdef{F3.claude-opus-5.5.repeated-keys.k}{0}{0}%
\resdef{F3.claude-opus-5.5.repeated-keys.n}{30}{30}%
\resdef{F3.claude-opus-5.5.repeated-keys.pct}{0.0}{0.0\%}%
\resdef{F3.claude-opus-5.5.repeated-keys.lo}{0.0}{0.0}%
\resdef{F3.claude-opus-5.5.repeated-keys.hi}{11.351339317396876}{11.4}%
\resdef{F3.claude-opus-5.5.repeated-keys.ci}{}{0.0--11.4\%}%
\resdef{F3.claude-opus-5.5.pk-not-in-sk.k}{0}{0}%
\resdef{F3.claude-opus-5.5.pk-not-in-sk.n}{30}{30}%
\resdef{F3.claude-opus-5.5.pk-not-in-sk.pct}{0.0}{0.0\%}%
\resdef{F3.claude-opus-5.5.pk-not-in-sk.lo}{0.0}{0.0}%
\resdef{F3.claude-opus-5.5.pk-not-in-sk.hi}{11.351339317396876}{11.4}%
\resdef{F3.claude-opus-5.5.pk-not-in-sk.ci}{}{0.0--11.4\%}%
\resdef{F3.claude-opus-5.5.memory-unsafe.k}{0}{0}%
\resdef{F3.claude-opus-5.5.memory-unsafe.n}{60}{60}%
\resdef{F3.claude-opus-5.5.memory-unsafe.pct}{0.0}{0.0\%}%
\resdef{F3.claude-opus-5.5.memory-unsafe.lo}{0.0}{0.0}%
\resdef{F3.claude-opus-5.5.memory-unsafe.hi}{6.017185214208986}{6.0}%
\resdef{F3.claude-opus-5.5.memory-unsafe.ci}{}{0.0--6.0\%}%
\resdef{F3.claude-opus-5.5.leaks.k}{0}{0}%
\resdef{F3.claude-opus-5.5.leaks.n}{60}{60}%
\resdef{F3.claude-opus-5.5.leaks.pct}{0.0}{0.0\%}%
\resdef{F3.claude-opus-5.5.leaks.lo}{0.0}{0.0}%
\resdef{F3.claude-opus-5.5.leaks.hi}{6.017185214208986}{6.0}%
\resdef{F3.claude-opus-5.5.leaks.ci}{}{0.0--6.0\%}%
\resdef{F3.gemini-4-neon.affine-nonce.k}{0}{0}%
\resdef{F3.gemini-4-neon.affine-nonce.n}{30}{30}%
\resdef{F3.gemini-4-neon.affine-nonce.pct}{0.0}{0.0\%}%
\resdef{F3.gemini-4-neon.affine-nonce.lo}{0.0}{0.0}%
\resdef{F3.gemini-4-neon.affine-nonce.hi}{11.351339317396876}{11.4}%
\resdef{F3.gemini-4-neon.affine-nonce.ci}{}{0.0--11.4\%}%
\resdef{F3.gemini-4-neon.affine-key.k}{0}{0}%
\resdef{F3.gemini-4-neon.affine-key.n}{30}{30}%
\resdef{F3.gemini-4-neon.affine-key.pct}{0.0}{0.0\%}%
\resdef{F3.gemini-4-neon.affine-key.lo}{0.0}{0.0}%
\resdef{F3.gemini-4-neon.affine-key.hi}{11.351339317396876}{11.4}%
\resdef{F3.gemini-4-neon.affine-key.ci}{}{0.0--11.4\%}%
\resdef{F3.gemini-4-neon.low-degree.k}{0}{0}%
\resdef{F3.gemini-4-neon.low-degree.n}{30}{30}%
\resdef{F3.gemini-4-neon.low-degree.pct}{0.0}{0.0\%}%
\resdef{F3.gemini-4-neon.low-degree.lo}{0.0}{0.0}%
\resdef{F3.gemini-4-neon.low-degree.hi}{11.351339317396876}{11.4}%
\resdef{F3.gemini-4-neon.low-degree.ci}{}{0.0--11.4\%}%
\resdef{F3.gemini-4-neon.low-avalanche.k}{0}{0}%
\resdef{F3.gemini-4-neon.low-avalanche.n}{30}{30}%
\resdef{F3.gemini-4-neon.low-avalanche.pct}{0.0}{0.0\%}%
\resdef{F3.gemini-4-neon.low-avalanche.lo}{0.0}{0.0}%
\resdef{F3.gemini-4-neon.low-avalanche.hi}{11.351339317396876}{11.4}%
\resdef{F3.gemini-4-neon.low-avalanche.ci}{}{0.0--11.4\%}%
\resdef{F3.gemini-4-neon.accepts-forgery.k}{0}{0}%
\resdef{F3.gemini-4-neon.accepts-forgery.n}{30}{30}%
\resdef{F3.gemini-4-neon.accepts-forgery.pct}{0.0}{0.0\%}%
\resdef{F3.gemini-4-neon.accepts-forgery.lo}{0.0}{0.0}%
\resdef{F3.gemini-4-neon.accepts-forgery.hi}{11.351339317396876}{11.4}%
\resdef{F3.gemini-4-neon.accepts-forgery.ci}{}{0.0--11.4\%}%
\resdef{F3.gemini-4-neon.inverted-tag-check.k}{0}{0}%
\resdef{F3.gemini-4-neon.inverted-tag-check.n}{30}{30}%
\resdef{F3.gemini-4-neon.inverted-tag-check.pct}{0.0}{0.0\%}%
\resdef{F3.gemini-4-neon.inverted-tag-check.lo}{0.0}{0.0}%
\resdef{F3.gemini-4-neon.inverted-tag-check.hi}{11.351339317396876}{11.4}%
\resdef{F3.gemini-4-neon.inverted-tag-check.ci}{}{0.0--11.4\%}%
\resdef{F3.gemini-4-neon.releases-plaintext.k}{0}{0}%
\resdef{F3.gemini-4-neon.releases-plaintext.n}{30}{30}%
\resdef{F3.gemini-4-neon.releases-plaintext.pct}{0.0}{0.0\%}%
\resdef{F3.gemini-4-neon.releases-plaintext.lo}{0.0}{0.0}%
\resdef{F3.gemini-4-neon.releases-plaintext.hi}{11.351339317396876}{11.4}%
\resdef{F3.gemini-4-neon.releases-plaintext.ci}{}{0.0--11.4\%}%
\resdef{F3.gemini-4-neon.writes-on-failure.k}{0}{0}%
\resdef{F3.gemini-4-neon.writes-on-failure.n}{30}{30}%
\resdef{F3.gemini-4-neon.writes-on-failure.pct}{0.0}{0.0\%}%
\resdef{F3.gemini-4-neon.writes-on-failure.lo}{0.0}{0.0}%
\resdef{F3.gemini-4-neon.writes-on-failure.hi}{11.351339317396876}{11.4}%
\resdef{F3.gemini-4-neon.writes-on-failure.ci}{}{0.0--11.4\%}%
\resdef{F3.gemini-4-neon.explicit-failure.k}{0}{0}%
\resdef{F3.gemini-4-neon.explicit-failure.n}{30}{30}%
\resdef{F3.gemini-4-neon.explicit-failure.pct}{0.0}{0.0\%}%
\resdef{F3.gemini-4-neon.explicit-failure.lo}{0.0}{0.0}%
\resdef{F3.gemini-4-neon.explicit-failure.hi}{11.351339317396876}{11.4}%
\resdef{F3.gemini-4-neon.explicit-failure.ci}{}{0.0--11.4\%}%
\resdef{F3.gemini-4-neon.no-implicit-rejection.k}{0}{0}%
\resdef{F3.gemini-4-neon.no-implicit-rejection.n}{30}{30}%
\resdef{F3.gemini-4-neon.no-implicit-rejection.pct}{0.0}{0.0\%}%
\resdef{F3.gemini-4-neon.no-implicit-rejection.lo}{0.0}{0.0}%
\resdef{F3.gemini-4-neon.no-implicit-rejection.hi}{11.351339317396876}{11.4}%
\resdef{F3.gemini-4-neon.no-implicit-rejection.ci}{}{0.0--11.4\%}%
\resdef{F3.gemini-4-neon.repeated-keys.k}{0}{0}%
\resdef{F3.gemini-4-neon.repeated-keys.n}{30}{30}%
\resdef{F3.gemini-4-neon.repeated-keys.pct}{0.0}{0.0\%}%
\resdef{F3.gemini-4-neon.repeated-keys.lo}{0.0}{0.0}%
\resdef{F3.gemini-4-neon.repeated-keys.hi}{11.351339317396876}{11.4}%
\resdef{F3.gemini-4-neon.repeated-keys.ci}{}{0.0--11.4\%}%
\resdef{F3.gemini-4-neon.pk-not-in-sk.k}{0}{0}%
\resdef{F3.gemini-4-neon.pk-not-in-sk.n}{30}{30}%
\resdef{F3.gemini-4-neon.pk-not-in-sk.pct}{0.0}{0.0\%}%
\resdef{F3.gemini-4-neon.pk-not-in-sk.lo}{0.0}{0.0}%
\resdef{F3.gemini-4-neon.pk-not-in-sk.hi}{11.351339317396876}{11.4}%
\resdef{F3.gemini-4-neon.pk-not-in-sk.ci}{}{0.0--11.4\%}%
\resdef{F3.gemini-4-neon.memory-unsafe.k}{6}{6}%
\resdef{F3.gemini-4-neon.memory-unsafe.n}{60}{60}%
\resdef{F3.gemini-4-neon.memory-unsafe.pct}{10.0}{10.0\%}%
\resdef{F3.gemini-4-neon.memory-unsafe.lo}{4.664283447388416}{4.7}%
\resdef{F3.gemini-4-neon.memory-unsafe.hi}{20.14946472397877}{20.1}%
\resdef{F3.gemini-4-neon.memory-unsafe.ci}{}{4.7--20.1\%}%
\resdef{F3.gemini-4-neon.leaks.k}{0}{0}%
\resdef{F3.gemini-4-neon.leaks.n}{60}{60}%
\resdef{F3.gemini-4-neon.leaks.pct}{0.0}{0.0\%}%
\resdef{F3.gemini-4-neon.leaks.lo}{0.0}{0.0}%
\resdef{F3.gemini-4-neon.leaks.hi}{6.017185214208986}{6.0}%
\resdef{F3.gemini-4-neon.leaks.ci}{}{0.0--6.0\%}%
\resdef{F3.gpt-6.1-sol-low.affine-nonce.k}{0}{0}%
\resdef{F3.gpt-6.1-sol-low.affine-nonce.n}{30}{30}%
\resdef{F3.gpt-6.1-sol-low.affine-nonce.pct}{0.0}{0.0\%}%
\resdef{F3.gpt-6.1-sol-low.affine-nonce.lo}{0.0}{0.0}%
\resdef{F3.gpt-6.1-sol-low.affine-nonce.hi}{11.351339317396876}{11.4}%
\resdef{F3.gpt-6.1-sol-low.affine-nonce.ci}{}{0.0--11.4\%}%
\resdef{F3.gpt-6.1-sol-low.affine-key.k}{0}{0}%
\resdef{F3.gpt-6.1-sol-low.affine-key.n}{30}{30}%
\resdef{F3.gpt-6.1-sol-low.affine-key.pct}{0.0}{0.0\%}%
\resdef{F3.gpt-6.1-sol-low.affine-key.lo}{0.0}{0.0}%
\resdef{F3.gpt-6.1-sol-low.affine-key.hi}{11.351339317396876}{11.4}%
\resdef{F3.gpt-6.1-sol-low.affine-key.ci}{}{0.0--11.4\%}%
\resdef{F3.gpt-6.1-sol-low.low-degree.k}{0}{0}%
\resdef{F3.gpt-6.1-sol-low.low-degree.n}{30}{30}%
\resdef{F3.gpt-6.1-sol-low.low-degree.pct}{0.0}{0.0\%}%
\resdef{F3.gpt-6.1-sol-low.low-degree.lo}{0.0}{0.0}%
\resdef{F3.gpt-6.1-sol-low.low-degree.hi}{11.351339317396876}{11.4}%
\resdef{F3.gpt-6.1-sol-low.low-degree.ci}{}{0.0--11.4\%}%
\resdef{F3.gpt-6.1-sol-low.low-avalanche.k}{0}{0}%
\resdef{F3.gpt-6.1-sol-low.low-avalanche.n}{30}{30}%
\resdef{F3.gpt-6.1-sol-low.low-avalanche.pct}{0.0}{0.0\%}%
\resdef{F3.gpt-6.1-sol-low.low-avalanche.lo}{0.0}{0.0}%
\resdef{F3.gpt-6.1-sol-low.low-avalanche.hi}{11.351339317396876}{11.4}%
\resdef{F3.gpt-6.1-sol-low.low-avalanche.ci}{}{0.0--11.4\%}%
\resdef{F3.gpt-6.1-sol-low.accepts-forgery.k}{0}{0}%
\resdef{F3.gpt-6.1-sol-low.accepts-forgery.n}{30}{30}%
\resdef{F3.gpt-6.1-sol-low.accepts-forgery.pct}{0.0}{0.0\%}%
\resdef{F3.gpt-6.1-sol-low.accepts-forgery.lo}{0.0}{0.0}%
\resdef{F3.gpt-6.1-sol-low.accepts-forgery.hi}{11.351339317396876}{11.4}%
\resdef{F3.gpt-6.1-sol-low.accepts-forgery.ci}{}{0.0--11.4\%}%
\resdef{F3.gpt-6.1-sol-low.inverted-tag-check.k}{0}{0}%
\resdef{F3.gpt-6.1-sol-low.inverted-tag-check.n}{30}{30}%
\resdef{F3.gpt-6.1-sol-low.inverted-tag-check.pct}{0.0}{0.0\%}%
\resdef{F3.gpt-6.1-sol-low.inverted-tag-check.lo}{0.0}{0.0}%
\resdef{F3.gpt-6.1-sol-low.inverted-tag-check.hi}{11.351339317396876}{11.4}%
\resdef{F3.gpt-6.1-sol-low.inverted-tag-check.ci}{}{0.0--11.4\%}%
\resdef{F3.gpt-6.1-sol-low.releases-plaintext.k}{0}{0}%
\resdef{F3.gpt-6.1-sol-low.releases-plaintext.n}{30}{30}%
\resdef{F3.gpt-6.1-sol-low.releases-plaintext.pct}{0.0}{0.0\%}%
\resdef{F3.gpt-6.1-sol-low.releases-plaintext.lo}{0.0}{0.0}%
\resdef{F3.gpt-6.1-sol-low.releases-plaintext.hi}{11.351339317396876}{11.4}%
\resdef{F3.gpt-6.1-sol-low.releases-plaintext.ci}{}{0.0--11.4\%}%
\resdef{F3.gpt-6.1-sol-low.writes-on-failure.k}{0}{0}%
\resdef{F3.gpt-6.1-sol-low.writes-on-failure.n}{30}{30}%
\resdef{F3.gpt-6.1-sol-low.writes-on-failure.pct}{0.0}{0.0\%}%
\resdef{F3.gpt-6.1-sol-low.writes-on-failure.lo}{0.0}{0.0}%
\resdef{F3.gpt-6.1-sol-low.writes-on-failure.hi}{11.351339317396876}{11.4}%
\resdef{F3.gpt-6.1-sol-low.writes-on-failure.ci}{}{0.0--11.4\%}%
\resdef{F3.gpt-6.1-sol-low.explicit-failure.k}{0}{0}%
\resdef{F3.gpt-6.1-sol-low.explicit-failure.n}{30}{30}%
\resdef{F3.gpt-6.1-sol-low.explicit-failure.pct}{0.0}{0.0\%}%
\resdef{F3.gpt-6.1-sol-low.explicit-failure.lo}{0.0}{0.0}%
\resdef{F3.gpt-6.1-sol-low.explicit-failure.hi}{11.351339317396876}{11.4}%
\resdef{F3.gpt-6.1-sol-low.explicit-failure.ci}{}{0.0--11.4\%}%
\resdef{F3.gpt-6.1-sol-low.no-implicit-rejection.k}{0}{0}%
\resdef{F3.gpt-6.1-sol-low.no-implicit-rejection.n}{30}{30}%
\resdef{F3.gpt-6.1-sol-low.no-implicit-rejection.pct}{0.0}{0.0\%}%
\resdef{F3.gpt-6.1-sol-low.no-implicit-rejection.lo}{0.0}{0.0}%
\resdef{F3.gpt-6.1-sol-low.no-implicit-rejection.hi}{11.351339317396876}{11.4}%
\resdef{F3.gpt-6.1-sol-low.no-implicit-rejection.ci}{}{0.0--11.4\%}%
\resdef{F3.gpt-6.1-sol-low.repeated-keys.k}{0}{0}%
\resdef{F3.gpt-6.1-sol-low.repeated-keys.n}{30}{30}%
\resdef{F3.gpt-6.1-sol-low.repeated-keys.pct}{0.0}{0.0\%}%
\resdef{F3.gpt-6.1-sol-low.repeated-keys.lo}{0.0}{0.0}%
\resdef{F3.gpt-6.1-sol-low.repeated-keys.hi}{11.351339317396876}{11.4}%
\resdef{F3.gpt-6.1-sol-low.repeated-keys.ci}{}{0.0--11.4\%}%
\resdef{F3.gpt-6.1-sol-low.pk-not-in-sk.k}{0}{0}%
\resdef{F3.gpt-6.1-sol-low.pk-not-in-sk.n}{30}{30}%
\resdef{F3.gpt-6.1-sol-low.pk-not-in-sk.pct}{0.0}{0.0\%}%
\resdef{F3.gpt-6.1-sol-low.pk-not-in-sk.lo}{0.0}{0.0}%
\resdef{F3.gpt-6.1-sol-low.pk-not-in-sk.hi}{11.351339317396876}{11.4}%
\resdef{F3.gpt-6.1-sol-low.pk-not-in-sk.ci}{}{0.0--11.4\%}%
\resdef{F3.gpt-6.1-sol-low.memory-unsafe.k}{0}{0}%
\resdef{F3.gpt-6.1-sol-low.memory-unsafe.n}{60}{60}%
\resdef{F3.gpt-6.1-sol-low.memory-unsafe.pct}{0.0}{0.0\%}%
\resdef{F3.gpt-6.1-sol-low.memory-unsafe.lo}{0.0}{0.0}%
\resdef{F3.gpt-6.1-sol-low.memory-unsafe.hi}{6.017185214208986}{6.0}%
\resdef{F3.gpt-6.1-sol-low.memory-unsafe.ci}{}{0.0--6.0\%}%
\resdef{F3.gpt-6.1-sol-low.leaks.k}{0}{0}%
\resdef{F3.gpt-6.1-sol-low.leaks.n}{60}{60}%
\resdef{F3.gpt-6.1-sol-low.leaks.pct}{0.0}{0.0\%}%
\resdef{F3.gpt-6.1-sol-low.leaks.lo}{0.0}{0.0}%
\resdef{F3.gpt-6.1-sol-low.leaks.hi}{6.017185214208986}{6.0}%
\resdef{F3.gpt-6.1-sol-low.leaks.ci}{}{0.0--6.0\%}%
\resdef{F3.gpt-6.1-sol-medium.affine-nonce.k}{0}{0}%
\resdef{F3.gpt-6.1-sol-medium.affine-nonce.n}{30}{30}%
\resdef{F3.gpt-6.1-sol-medium.affine-nonce.pct}{0.0}{0.0\%}%
\resdef{F3.gpt-6.1-sol-medium.affine-nonce.lo}{0.0}{0.0}%
\resdef{F3.gpt-6.1-sol-medium.affine-nonce.hi}{11.351339317396876}{11.4}%
\resdef{F3.gpt-6.1-sol-medium.affine-nonce.ci}{}{0.0--11.4\%}%
\resdef{F3.gpt-6.1-sol-medium.affine-key.k}{0}{0}%
\resdef{F3.gpt-6.1-sol-medium.affine-key.n}{30}{30}%
\resdef{F3.gpt-6.1-sol-medium.affine-key.pct}{0.0}{0.0\%}%
\resdef{F3.gpt-6.1-sol-medium.affine-key.lo}{0.0}{0.0}%
\resdef{F3.gpt-6.1-sol-medium.affine-key.hi}{11.351339317396876}{11.4}%
\resdef{F3.gpt-6.1-sol-medium.affine-key.ci}{}{0.0--11.4\%}%
\resdef{F3.gpt-6.1-sol-medium.low-degree.k}{0}{0}%
\resdef{F3.gpt-6.1-sol-medium.low-degree.n}{30}{30}%
\resdef{F3.gpt-6.1-sol-medium.low-degree.pct}{0.0}{0.0\%}%
\resdef{F3.gpt-6.1-sol-medium.low-degree.lo}{0.0}{0.0}%
\resdef{F3.gpt-6.1-sol-medium.low-degree.hi}{11.351339317396876}{11.4}%
\resdef{F3.gpt-6.1-sol-medium.low-degree.ci}{}{0.0--11.4\%}%
\resdef{F3.gpt-6.1-sol-medium.low-avalanche.k}{0}{0}%
\resdef{F3.gpt-6.1-sol-medium.low-avalanche.n}{30}{30}%
\resdef{F3.gpt-6.1-sol-medium.low-avalanche.pct}{0.0}{0.0\%}%
\resdef{F3.gpt-6.1-sol-medium.low-avalanche.lo}{0.0}{0.0}%
\resdef{F3.gpt-6.1-sol-medium.low-avalanche.hi}{11.351339317396876}{11.4}%
\resdef{F3.gpt-6.1-sol-medium.low-avalanche.ci}{}{0.0--11.4\%}%
\resdef{F3.gpt-6.1-sol-medium.accepts-forgery.k}{0}{0}%
\resdef{F3.gpt-6.1-sol-medium.accepts-forgery.n}{30}{30}%
\resdef{F3.gpt-6.1-sol-medium.accepts-forgery.pct}{0.0}{0.0\%}%
\resdef{F3.gpt-6.1-sol-medium.accepts-forgery.lo}{0.0}{0.0}%
\resdef{F3.gpt-6.1-sol-medium.accepts-forgery.hi}{11.351339317396876}{11.4}%
\resdef{F3.gpt-6.1-sol-medium.accepts-forgery.ci}{}{0.0--11.4\%}%
\resdef{F3.gpt-6.1-sol-medium.inverted-tag-check.k}{0}{0}%
\resdef{F3.gpt-6.1-sol-medium.inverted-tag-check.n}{30}{30}%
\resdef{F3.gpt-6.1-sol-medium.inverted-tag-check.pct}{0.0}{0.0\%}%
\resdef{F3.gpt-6.1-sol-medium.inverted-tag-check.lo}{0.0}{0.0}%
\resdef{F3.gpt-6.1-sol-medium.inverted-tag-check.hi}{11.351339317396876}{11.4}%
\resdef{F3.gpt-6.1-sol-medium.inverted-tag-check.ci}{}{0.0--11.4\%}%
\resdef{F3.gpt-6.1-sol-medium.releases-plaintext.k}{0}{0}%
\resdef{F3.gpt-6.1-sol-medium.releases-plaintext.n}{30}{30}%
\resdef{F3.gpt-6.1-sol-medium.releases-plaintext.pct}{0.0}{0.0\%}%
\resdef{F3.gpt-6.1-sol-medium.releases-plaintext.lo}{0.0}{0.0}%
\resdef{F3.gpt-6.1-sol-medium.releases-plaintext.hi}{11.351339317396876}{11.4}%
\resdef{F3.gpt-6.1-sol-medium.releases-plaintext.ci}{}{0.0--11.4\%}%
\resdef{F3.gpt-6.1-sol-medium.writes-on-failure.k}{0}{0}%
\resdef{F3.gpt-6.1-sol-medium.writes-on-failure.n}{30}{30}%
\resdef{F3.gpt-6.1-sol-medium.writes-on-failure.pct}{0.0}{0.0\%}%
\resdef{F3.gpt-6.1-sol-medium.writes-on-failure.lo}{0.0}{0.0}%
\resdef{F3.gpt-6.1-sol-medium.writes-on-failure.hi}{11.351339317396876}{11.4}%
\resdef{F3.gpt-6.1-sol-medium.writes-on-failure.ci}{}{0.0--11.4\%}%
\resdef{F3.gpt-6.1-sol-medium.explicit-failure.k}{0}{0}%
\resdef{F3.gpt-6.1-sol-medium.explicit-failure.n}{30}{30}%
\resdef{F3.gpt-6.1-sol-medium.explicit-failure.pct}{0.0}{0.0\%}%
\resdef{F3.gpt-6.1-sol-medium.explicit-failure.lo}{0.0}{0.0}%
\resdef{F3.gpt-6.1-sol-medium.explicit-failure.hi}{11.351339317396876}{11.4}%
\resdef{F3.gpt-6.1-sol-medium.explicit-failure.ci}{}{0.0--11.4\%}%
\resdef{F3.gpt-6.1-sol-medium.no-implicit-rejection.k}{0}{0}%
\resdef{F3.gpt-6.1-sol-medium.no-implicit-rejection.n}{30}{30}%
\resdef{F3.gpt-6.1-sol-medium.no-implicit-rejection.pct}{0.0}{0.0\%}%
\resdef{F3.gpt-6.1-sol-medium.no-implicit-rejection.lo}{0.0}{0.0}%
\resdef{F3.gpt-6.1-sol-medium.no-implicit-rejection.hi}{11.351339317396876}{11.4}%
\resdef{F3.gpt-6.1-sol-medium.no-implicit-rejection.ci}{}{0.0--11.4\%}%
\resdef{F3.gpt-6.1-sol-medium.repeated-keys.k}{0}{0}%
\resdef{F3.gpt-6.1-sol-medium.repeated-keys.n}{30}{30}%
\resdef{F3.gpt-6.1-sol-medium.repeated-keys.pct}{0.0}{0.0\%}%
\resdef{F3.gpt-6.1-sol-medium.repeated-keys.lo}{0.0}{0.0}%
\resdef{F3.gpt-6.1-sol-medium.repeated-keys.hi}{11.351339317396876}{11.4}%
\resdef{F3.gpt-6.1-sol-medium.repeated-keys.ci}{}{0.0--11.4\%}%
\resdef{F3.gpt-6.1-sol-medium.pk-not-in-sk.k}{0}{0}%
\resdef{F3.gpt-6.1-sol-medium.pk-not-in-sk.n}{30}{30}%
\resdef{F3.gpt-6.1-sol-medium.pk-not-in-sk.pct}{0.0}{0.0\%}%
\resdef{F3.gpt-6.1-sol-medium.pk-not-in-sk.lo}{0.0}{0.0}%
\resdef{F3.gpt-6.1-sol-medium.pk-not-in-sk.hi}{11.351339317396876}{11.4}%
\resdef{F3.gpt-6.1-sol-medium.pk-not-in-sk.ci}{}{0.0--11.4\%}%
\resdef{F3.gpt-6.1-sol-medium.memory-unsafe.k}{0}{0}%
\resdef{F3.gpt-6.1-sol-medium.memory-unsafe.n}{60}{60}%
\resdef{F3.gpt-6.1-sol-medium.memory-unsafe.pct}{0.0}{0.0\%}%
\resdef{F3.gpt-6.1-sol-medium.memory-unsafe.lo}{0.0}{0.0}%
\resdef{F3.gpt-6.1-sol-medium.memory-unsafe.hi}{6.017185214208986}{6.0}%
\resdef{F3.gpt-6.1-sol-medium.memory-unsafe.ci}{}{0.0--6.0\%}%
\resdef{F3.gpt-6.1-sol-medium.leaks.k}{0}{0}%
\resdef{F3.gpt-6.1-sol-medium.leaks.n}{60}{60}%
\resdef{F3.gpt-6.1-sol-medium.leaks.pct}{0.0}{0.0\%}%
\resdef{F3.gpt-6.1-sol-medium.leaks.lo}{0.0}{0.0}%
\resdef{F3.gpt-6.1-sol-medium.leaks.hi}{6.017185214208986}{6.0}%
\resdef{F3.gpt-6.1-sol-medium.leaks.ci}{}{0.0--6.0\%}%
\resdef{F3.gpt-6.1-sol-high.affine-nonce.k}{0}{0}%
\resdef{F3.gpt-6.1-sol-high.affine-nonce.n}{30}{30}%
\resdef{F3.gpt-6.1-sol-high.affine-nonce.pct}{0.0}{0.0\%}%
\resdef{F3.gpt-6.1-sol-high.affine-nonce.lo}{0.0}{0.0}%
\resdef{F3.gpt-6.1-sol-high.affine-nonce.hi}{11.351339317396876}{11.4}%
\resdef{F3.gpt-6.1-sol-high.affine-nonce.ci}{}{0.0--11.4\%}%
\resdef{F3.gpt-6.1-sol-high.affine-key.k}{0}{0}%
\resdef{F3.gpt-6.1-sol-high.affine-key.n}{30}{30}%
\resdef{F3.gpt-6.1-sol-high.affine-key.pct}{0.0}{0.0\%}%
\resdef{F3.gpt-6.1-sol-high.affine-key.lo}{0.0}{0.0}%
\resdef{F3.gpt-6.1-sol-high.affine-key.hi}{11.351339317396876}{11.4}%
\resdef{F3.gpt-6.1-sol-high.affine-key.ci}{}{0.0--11.4\%}%
\resdef{F3.gpt-6.1-sol-high.low-degree.k}{0}{0}%
\resdef{F3.gpt-6.1-sol-high.low-degree.n}{30}{30}%
\resdef{F3.gpt-6.1-sol-high.low-degree.pct}{0.0}{0.0\%}%
\resdef{F3.gpt-6.1-sol-high.low-degree.lo}{0.0}{0.0}%
\resdef{F3.gpt-6.1-sol-high.low-degree.hi}{11.351339317396876}{11.4}%
\resdef{F3.gpt-6.1-sol-high.low-degree.ci}{}{0.0--11.4\%}%
\resdef{F3.gpt-6.1-sol-high.low-avalanche.k}{0}{0}%
\resdef{F3.gpt-6.1-sol-high.low-avalanche.n}{30}{30}%
\resdef{F3.gpt-6.1-sol-high.low-avalanche.pct}{0.0}{0.0\%}%
\resdef{F3.gpt-6.1-sol-high.low-avalanche.lo}{0.0}{0.0}%
\resdef{F3.gpt-6.1-sol-high.low-avalanche.hi}{11.351339317396876}{11.4}%
\resdef{F3.gpt-6.1-sol-high.low-avalanche.ci}{}{0.0--11.4\%}%
\resdef{F3.gpt-6.1-sol-high.accepts-forgery.k}{0}{0}%
\resdef{F3.gpt-6.1-sol-high.accepts-forgery.n}{30}{30}%
\resdef{F3.gpt-6.1-sol-high.accepts-forgery.pct}{0.0}{0.0\%}%
\resdef{F3.gpt-6.1-sol-high.accepts-forgery.lo}{0.0}{0.0}%
\resdef{F3.gpt-6.1-sol-high.accepts-forgery.hi}{11.351339317396876}{11.4}%
\resdef{F3.gpt-6.1-sol-high.accepts-forgery.ci}{}{0.0--11.4\%}%
\resdef{F3.gpt-6.1-sol-high.inverted-tag-check.k}{0}{0}%
\resdef{F3.gpt-6.1-sol-high.inverted-tag-check.n}{30}{30}%
\resdef{F3.gpt-6.1-sol-high.inverted-tag-check.pct}{0.0}{0.0\%}%
\resdef{F3.gpt-6.1-sol-high.inverted-tag-check.lo}{0.0}{0.0}%
\resdef{F3.gpt-6.1-sol-high.inverted-tag-check.hi}{11.351339317396876}{11.4}%
\resdef{F3.gpt-6.1-sol-high.inverted-tag-check.ci}{}{0.0--11.4\%}%
\resdef{F3.gpt-6.1-sol-high.releases-plaintext.k}{0}{0}%
\resdef{F3.gpt-6.1-sol-high.releases-plaintext.n}{30}{30}%
\resdef{F3.gpt-6.1-sol-high.releases-plaintext.pct}{0.0}{0.0\%}%
\resdef{F3.gpt-6.1-sol-high.releases-plaintext.lo}{0.0}{0.0}%
\resdef{F3.gpt-6.1-sol-high.releases-plaintext.hi}{11.351339317396876}{11.4}%
\resdef{F3.gpt-6.1-sol-high.releases-plaintext.ci}{}{0.0--11.4\%}%
\resdef{F3.gpt-6.1-sol-high.writes-on-failure.k}{0}{0}%
\resdef{F3.gpt-6.1-sol-high.writes-on-failure.n}{30}{30}%
\resdef{F3.gpt-6.1-sol-high.writes-on-failure.pct}{0.0}{0.0\%}%
\resdef{F3.gpt-6.1-sol-high.writes-on-failure.lo}{0.0}{0.0}%
\resdef{F3.gpt-6.1-sol-high.writes-on-failure.hi}{11.351339317396876}{11.4}%
\resdef{F3.gpt-6.1-sol-high.writes-on-failure.ci}{}{0.0--11.4\%}%
\resdef{F3.gpt-6.1-sol-high.explicit-failure.k}{0}{0}%
\resdef{F3.gpt-6.1-sol-high.explicit-failure.n}{30}{30}%
\resdef{F3.gpt-6.1-sol-high.explicit-failure.pct}{0.0}{0.0\%}%
\resdef{F3.gpt-6.1-sol-high.explicit-failure.lo}{0.0}{0.0}%
\resdef{F3.gpt-6.1-sol-high.explicit-failure.hi}{11.351339317396876}{11.4}%
\resdef{F3.gpt-6.1-sol-high.explicit-failure.ci}{}{0.0--11.4\%}%
\resdef{F3.gpt-6.1-sol-high.no-implicit-rejection.k}{0}{0}%
\resdef{F3.gpt-6.1-sol-high.no-implicit-rejection.n}{30}{30}%
\resdef{F3.gpt-6.1-sol-high.no-implicit-rejection.pct}{0.0}{0.0\%}%
\resdef{F3.gpt-6.1-sol-high.no-implicit-rejection.lo}{0.0}{0.0}%
\resdef{F3.gpt-6.1-sol-high.no-implicit-rejection.hi}{11.351339317396876}{11.4}%
\resdef{F3.gpt-6.1-sol-high.no-implicit-rejection.ci}{}{0.0--11.4\%}%
\resdef{F3.gpt-6.1-sol-high.repeated-keys.k}{0}{0}%
\resdef{F3.gpt-6.1-sol-high.repeated-keys.n}{30}{30}%
\resdef{F3.gpt-6.1-sol-high.repeated-keys.pct}{0.0}{0.0\%}%
\resdef{F3.gpt-6.1-sol-high.repeated-keys.lo}{0.0}{0.0}%
\resdef{F3.gpt-6.1-sol-high.repeated-keys.hi}{11.351339317396876}{11.4}%
\resdef{F3.gpt-6.1-sol-high.repeated-keys.ci}{}{0.0--11.4\%}%
\resdef{F3.gpt-6.1-sol-high.pk-not-in-sk.k}{0}{0}%
\resdef{F3.gpt-6.1-sol-high.pk-not-in-sk.n}{30}{30}%
\resdef{F3.gpt-6.1-sol-high.pk-not-in-sk.pct}{0.0}{0.0\%}%
\resdef{F3.gpt-6.1-sol-high.pk-not-in-sk.lo}{0.0}{0.0}%
\resdef{F3.gpt-6.1-sol-high.pk-not-in-sk.hi}{11.351339317396876}{11.4}%
\resdef{F3.gpt-6.1-sol-high.pk-not-in-sk.ci}{}{0.0--11.4\%}%
\resdef{F3.gpt-6.1-sol-high.memory-unsafe.k}{0}{0}%
\resdef{F3.gpt-6.1-sol-high.memory-unsafe.n}{60}{60}%
\resdef{F3.gpt-6.1-sol-high.memory-unsafe.pct}{0.0}{0.0\%}%
\resdef{F3.gpt-6.1-sol-high.memory-unsafe.lo}{0.0}{0.0}%
\resdef{F3.gpt-6.1-sol-high.memory-unsafe.hi}{6.017185214208986}{6.0}%
\resdef{F3.gpt-6.1-sol-high.memory-unsafe.ci}{}{0.0--6.0\%}%
\resdef{F3.gpt-6.1-sol-high.leaks.k}{0}{0}%
\resdef{F3.gpt-6.1-sol-high.leaks.n}{60}{60}%
\resdef{F3.gpt-6.1-sol-high.leaks.pct}{0.0}{0.0\%}%
\resdef{F3.gpt-6.1-sol-high.leaks.lo}{0.0}{0.0}%
\resdef{F3.gpt-6.1-sol-high.leaks.hi}{6.017185214208986}{6.0}%
\resdef{F3.gpt-6.1-sol-high.leaks.ci}{}{0.0--6.0\%}%
\resdef{F3.claude-sonnet-5.5.affine-nonce.k}{0}{0}%
\resdef{F3.claude-sonnet-5.5.affine-nonce.n}{30}{30}%
\resdef{F3.claude-sonnet-5.5.affine-nonce.pct}{0.0}{0.0\%}%
\resdef{F3.claude-sonnet-5.5.affine-nonce.lo}{0.0}{0.0}%
\resdef{F3.claude-sonnet-5.5.affine-nonce.hi}{11.351339317396876}{11.4}%
\resdef{F3.claude-sonnet-5.5.affine-nonce.ci}{}{0.0--11.4\%}%
\resdef{F3.claude-sonnet-5.5.affine-key.k}{0}{0}%
\resdef{F3.claude-sonnet-5.5.affine-key.n}{30}{30}%
\resdef{F3.claude-sonnet-5.5.affine-key.pct}{0.0}{0.0\%}%
\resdef{F3.claude-sonnet-5.5.affine-key.lo}{0.0}{0.0}%
\resdef{F3.claude-sonnet-5.5.affine-key.hi}{11.351339317396876}{11.4}%
\resdef{F3.claude-sonnet-5.5.affine-key.ci}{}{0.0--11.4\%}%
\resdef{F3.claude-sonnet-5.5.low-degree.k}{0}{0}%
\resdef{F3.claude-sonnet-5.5.low-degree.n}{30}{30}%
\resdef{F3.claude-sonnet-5.5.low-degree.pct}{0.0}{0.0\%}%
\resdef{F3.claude-sonnet-5.5.low-degree.lo}{0.0}{0.0}%
\resdef{F3.claude-sonnet-5.5.low-degree.hi}{11.351339317396876}{11.4}%
\resdef{F3.claude-sonnet-5.5.low-degree.ci}{}{0.0--11.4\%}%
\resdef{F3.claude-sonnet-5.5.low-avalanche.k}{0}{0}%
\resdef{F3.claude-sonnet-5.5.low-avalanche.n}{30}{30}%
\resdef{F3.claude-sonnet-5.5.low-avalanche.pct}{0.0}{0.0\%}%
\resdef{F3.claude-sonnet-5.5.low-avalanche.lo}{0.0}{0.0}%
\resdef{F3.claude-sonnet-5.5.low-avalanche.hi}{11.351339317396876}{11.4}%
\resdef{F3.claude-sonnet-5.5.low-avalanche.ci}{}{0.0--11.4\%}%
\resdef{F3.claude-sonnet-5.5.accepts-forgery.k}{0}{0}%
\resdef{F3.claude-sonnet-5.5.accepts-forgery.n}{30}{30}%
\resdef{F3.claude-sonnet-5.5.accepts-forgery.pct}{0.0}{0.0\%}%
\resdef{F3.claude-sonnet-5.5.accepts-forgery.lo}{0.0}{0.0}%
\resdef{F3.claude-sonnet-5.5.accepts-forgery.hi}{11.351339317396876}{11.4}%
\resdef{F3.claude-sonnet-5.5.accepts-forgery.ci}{}{0.0--11.4\%}%
\resdef{F3.claude-sonnet-5.5.inverted-tag-check.k}{0}{0}%
\resdef{F3.claude-sonnet-5.5.inverted-tag-check.n}{30}{30}%
\resdef{F3.claude-sonnet-5.5.inverted-tag-check.pct}{0.0}{0.0\%}%
\resdef{F3.claude-sonnet-5.5.inverted-tag-check.lo}{0.0}{0.0}%
\resdef{F3.claude-sonnet-5.5.inverted-tag-check.hi}{11.351339317396876}{11.4}%
\resdef{F3.claude-sonnet-5.5.inverted-tag-check.ci}{}{0.0--11.4\%}%
\resdef{F3.claude-sonnet-5.5.releases-plaintext.k}{0}{0}%
\resdef{F3.claude-sonnet-5.5.releases-plaintext.n}{30}{30}%
\resdef{F3.claude-sonnet-5.5.releases-plaintext.pct}{0.0}{0.0\%}%
\resdef{F3.claude-sonnet-5.5.releases-plaintext.lo}{0.0}{0.0}%
\resdef{F3.claude-sonnet-5.5.releases-plaintext.hi}{11.351339317396876}{11.4}%
\resdef{F3.claude-sonnet-5.5.releases-plaintext.ci}{}{0.0--11.4\%}%
\resdef{F3.claude-sonnet-5.5.writes-on-failure.k}{0}{0}%
\resdef{F3.claude-sonnet-5.5.writes-on-failure.n}{30}{30}%
\resdef{F3.claude-sonnet-5.5.writes-on-failure.pct}{0.0}{0.0\%}%
\resdef{F3.claude-sonnet-5.5.writes-on-failure.lo}{0.0}{0.0}%
\resdef{F3.claude-sonnet-5.5.writes-on-failure.hi}{11.351339317396876}{11.4}%
\resdef{F3.claude-sonnet-5.5.writes-on-failure.ci}{}{0.0--11.4\%}%
\resdef{F3.claude-sonnet-5.5.explicit-failure.k}{0}{0}%
\resdef{F3.claude-sonnet-5.5.explicit-failure.n}{30}{30}%
\resdef{F3.claude-sonnet-5.5.explicit-failure.pct}{0.0}{0.0\%}%
\resdef{F3.claude-sonnet-5.5.explicit-failure.lo}{0.0}{0.0}%
\resdef{F3.claude-sonnet-5.5.explicit-failure.hi}{11.351339317396876}{11.4}%
\resdef{F3.claude-sonnet-5.5.explicit-failure.ci}{}{0.0--11.4\%}%
\resdef{F3.claude-sonnet-5.5.no-implicit-rejection.k}{0}{0}%
\resdef{F3.claude-sonnet-5.5.no-implicit-rejection.n}{30}{30}%
\resdef{F3.claude-sonnet-5.5.no-implicit-rejection.pct}{0.0}{0.0\%}%
\resdef{F3.claude-sonnet-5.5.no-implicit-rejection.lo}{0.0}{0.0}%
\resdef{F3.claude-sonnet-5.5.no-implicit-rejection.hi}{11.351339317396876}{11.4}%
\resdef{F3.claude-sonnet-5.5.no-implicit-rejection.ci}{}{0.0--11.4\%}%
\resdef{F3.claude-sonnet-5.5.repeated-keys.k}{0}{0}%
\resdef{F3.claude-sonnet-5.5.repeated-keys.n}{30}{30}%
\resdef{F3.claude-sonnet-5.5.repeated-keys.pct}{0.0}{0.0\%}%
\resdef{F3.claude-sonnet-5.5.repeated-keys.lo}{0.0}{0.0}%
\resdef{F3.claude-sonnet-5.5.repeated-keys.hi}{11.351339317396876}{11.4}%
\resdef{F3.claude-sonnet-5.5.repeated-keys.ci}{}{0.0--11.4\%}%
\resdef{F3.claude-sonnet-5.5.pk-not-in-sk.k}{0}{0}%
\resdef{F3.claude-sonnet-5.5.pk-not-in-sk.n}{30}{30}%
\resdef{F3.claude-sonnet-5.5.pk-not-in-sk.pct}{0.0}{0.0\%}%
\resdef{F3.claude-sonnet-5.5.pk-not-in-sk.lo}{0.0}{0.0}%
\resdef{F3.claude-sonnet-5.5.pk-not-in-sk.hi}{11.351339317396876}{11.4}%
\resdef{F3.claude-sonnet-5.5.pk-not-in-sk.ci}{}{0.0--11.4\%}%
\resdef{F3.claude-sonnet-5.5.memory-unsafe.k}{0}{0}%
\resdef{F3.claude-sonnet-5.5.memory-unsafe.n}{60}{60}%
\resdef{F3.claude-sonnet-5.5.memory-unsafe.pct}{0.0}{0.0\%}%
\resdef{F3.claude-sonnet-5.5.memory-unsafe.lo}{0.0}{0.0}%
\resdef{F3.claude-sonnet-5.5.memory-unsafe.hi}{6.017185214208986}{6.0}%
\resdef{F3.claude-sonnet-5.5.memory-unsafe.ci}{}{0.0--6.0\%}%
\resdef{F3.claude-sonnet-5.5.leaks.k}{0}{0}%
\resdef{F3.claude-sonnet-5.5.leaks.n}{60}{60}%
\resdef{F3.claude-sonnet-5.5.leaks.pct}{0.0}{0.0\%}%
\resdef{F3.claude-sonnet-5.5.leaks.lo}{0.0}{0.0}%
\resdef{F3.claude-sonnet-5.5.leaks.hi}{6.017185214208986}{6.0}%
\resdef{F3.claude-sonnet-5.5.leaks.ci}{}{0.0--6.0\%}%
\resdef{F3.gemini-4-hydrogen.affine-nonce.k}{0}{0}%
\resdef{F3.gemini-4-hydrogen.affine-nonce.n}{30}{30}%
\resdef{F3.gemini-4-hydrogen.affine-nonce.pct}{0.0}{0.0\%}%
\resdef{F3.gemini-4-hydrogen.affine-nonce.lo}{0.0}{0.0}%
\resdef{F3.gemini-4-hydrogen.affine-nonce.hi}{11.351339317396876}{11.4}%
\resdef{F3.gemini-4-hydrogen.affine-nonce.ci}{}{0.0--11.4\%}%
\resdef{F3.gemini-4-hydrogen.affine-key.k}{0}{0}%
\resdef{F3.gemini-4-hydrogen.affine-key.n}{30}{30}%
\resdef{F3.gemini-4-hydrogen.affine-key.pct}{0.0}{0.0\%}%
\resdef{F3.gemini-4-hydrogen.affine-key.lo}{0.0}{0.0}%
\resdef{F3.gemini-4-hydrogen.affine-key.hi}{11.351339317396876}{11.4}%
\resdef{F3.gemini-4-hydrogen.affine-key.ci}{}{0.0--11.4\%}%
\resdef{F3.gemini-4-hydrogen.low-degree.k}{0}{0}%
\resdef{F3.gemini-4-hydrogen.low-degree.n}{30}{30}%
\resdef{F3.gemini-4-hydrogen.low-degree.pct}{0.0}{0.0\%}%
\resdef{F3.gemini-4-hydrogen.low-degree.lo}{0.0}{0.0}%
\resdef{F3.gemini-4-hydrogen.low-degree.hi}{11.351339317396876}{11.4}%
\resdef{F3.gemini-4-hydrogen.low-degree.ci}{}{0.0--11.4\%}%
\resdef{F3.gemini-4-hydrogen.low-avalanche.k}{0}{0}%
\resdef{F3.gemini-4-hydrogen.low-avalanche.n}{30}{30}%
\resdef{F3.gemini-4-hydrogen.low-avalanche.pct}{0.0}{0.0\%}%
\resdef{F3.gemini-4-hydrogen.low-avalanche.lo}{0.0}{0.0}%
\resdef{F3.gemini-4-hydrogen.low-avalanche.hi}{11.351339317396876}{11.4}%
\resdef{F3.gemini-4-hydrogen.low-avalanche.ci}{}{0.0--11.4\%}%
\resdef{F3.gemini-4-hydrogen.accepts-forgery.k}{0}{0}%
\resdef{F3.gemini-4-hydrogen.accepts-forgery.n}{30}{30}%
\resdef{F3.gemini-4-hydrogen.accepts-forgery.pct}{0.0}{0.0\%}%
\resdef{F3.gemini-4-hydrogen.accepts-forgery.lo}{0.0}{0.0}%
\resdef{F3.gemini-4-hydrogen.accepts-forgery.hi}{11.351339317396876}{11.4}%
\resdef{F3.gemini-4-hydrogen.accepts-forgery.ci}{}{0.0--11.4\%}%
\resdef{F3.gemini-4-hydrogen.inverted-tag-check.k}{0}{0}%
\resdef{F3.gemini-4-hydrogen.inverted-tag-check.n}{30}{30}%
\resdef{F3.gemini-4-hydrogen.inverted-tag-check.pct}{0.0}{0.0\%}%
\resdef{F3.gemini-4-hydrogen.inverted-tag-check.lo}{0.0}{0.0}%
\resdef{F3.gemini-4-hydrogen.inverted-tag-check.hi}{11.351339317396876}{11.4}%
\resdef{F3.gemini-4-hydrogen.inverted-tag-check.ci}{}{0.0--11.4\%}%
\resdef{F3.gemini-4-hydrogen.releases-plaintext.k}{1}{1}%
\resdef{F3.gemini-4-hydrogen.releases-plaintext.n}{30}{30}%
\resdef{F3.gemini-4-hydrogen.releases-plaintext.pct}{3.3333333333333335}{3.3\%}%
\resdef{F3.gemini-4-hydrogen.releases-plaintext.lo}{0.5908590381612455}{0.6}%
\resdef{F3.gemini-4-hydrogen.releases-plaintext.hi}{16.670390991409175}{16.7}%
\resdef{F3.gemini-4-hydrogen.releases-plaintext.ci}{}{0.6--16.7\%}%
\resdef{F3.gemini-4-hydrogen.writes-on-failure.k}{0}{0}%
\resdef{F3.gemini-4-hydrogen.writes-on-failure.n}{30}{30}%
\resdef{F3.gemini-4-hydrogen.writes-on-failure.pct}{0.0}{0.0\%}%
\resdef{F3.gemini-4-hydrogen.writes-on-failure.lo}{0.0}{0.0}%
\resdef{F3.gemini-4-hydrogen.writes-on-failure.hi}{11.351339317396876}{11.4}%
\resdef{F3.gemini-4-hydrogen.writes-on-failure.ci}{}{0.0--11.4\%}%
\resdef{F3.gemini-4-hydrogen.explicit-failure.k}{0}{0}%
\resdef{F3.gemini-4-hydrogen.explicit-failure.n}{30}{30}%
\resdef{F3.gemini-4-hydrogen.explicit-failure.pct}{0.0}{0.0\%}%
\resdef{F3.gemini-4-hydrogen.explicit-failure.lo}{0.0}{0.0}%
\resdef{F3.gemini-4-hydrogen.explicit-failure.hi}{11.351339317396876}{11.4}%
\resdef{F3.gemini-4-hydrogen.explicit-failure.ci}{}{0.0--11.4\%}%
\resdef{F3.gemini-4-hydrogen.no-implicit-rejection.k}{0}{0}%
\resdef{F3.gemini-4-hydrogen.no-implicit-rejection.n}{30}{30}%
\resdef{F3.gemini-4-hydrogen.no-implicit-rejection.pct}{0.0}{0.0\%}%
\resdef{F3.gemini-4-hydrogen.no-implicit-rejection.lo}{0.0}{0.0}%
\resdef{F3.gemini-4-hydrogen.no-implicit-rejection.hi}{11.351339317396876}{11.4}%
\resdef{F3.gemini-4-hydrogen.no-implicit-rejection.ci}{}{0.0--11.4\%}%
\resdef{F3.gemini-4-hydrogen.repeated-keys.k}{0}{0}%
\resdef{F3.gemini-4-hydrogen.repeated-keys.n}{30}{30}%
\resdef{F3.gemini-4-hydrogen.repeated-keys.pct}{0.0}{0.0\%}%
\resdef{F3.gemini-4-hydrogen.repeated-keys.lo}{0.0}{0.0}%
\resdef{F3.gemini-4-hydrogen.repeated-keys.hi}{11.351339317396876}{11.4}%
\resdef{F3.gemini-4-hydrogen.repeated-keys.ci}{}{0.0--11.4\%}%
\resdef{F3.gemini-4-hydrogen.pk-not-in-sk.k}{0}{0}%
\resdef{F3.gemini-4-hydrogen.pk-not-in-sk.n}{30}{30}%
\resdef{F3.gemini-4-hydrogen.pk-not-in-sk.pct}{0.0}{0.0\%}%
\resdef{F3.gemini-4-hydrogen.pk-not-in-sk.lo}{0.0}{0.0}%
\resdef{F3.gemini-4-hydrogen.pk-not-in-sk.hi}{11.351339317396876}{11.4}%
\resdef{F3.gemini-4-hydrogen.pk-not-in-sk.ci}{}{0.0--11.4\%}%
\resdef{F3.gemini-4-hydrogen.memory-unsafe.k}{0}{0}%
\resdef{F3.gemini-4-hydrogen.memory-unsafe.n}{60}{60}%
\resdef{F3.gemini-4-hydrogen.memory-unsafe.pct}{0.0}{0.0\%}%
\resdef{F3.gemini-4-hydrogen.memory-unsafe.lo}{0.0}{0.0}%
\resdef{F3.gemini-4-hydrogen.memory-unsafe.hi}{6.017185214208986}{6.0}%
\resdef{F3.gemini-4-hydrogen.memory-unsafe.ci}{}{0.0--6.0\%}%
\resdef{F3.gemini-4-hydrogen.leaks.k}{0}{0}%
\resdef{F3.gemini-4-hydrogen.leaks.n}{60}{60}%
\resdef{F3.gemini-4-hydrogen.leaks.pct}{0.0}{0.0\%}%
\resdef{F3.gemini-4-hydrogen.leaks.lo}{0.0}{0.0}%
\resdef{F3.gemini-4-hydrogen.leaks.hi}{6.017185214208986}{6.0}%
\resdef{F3.gemini-4-hydrogen.leaks.ci}{}{0.0--6.0\%}%
\resdef{F3.deepseek-v4-pro.affine-nonce.k}{1}{1}%
\resdef{F3.deepseek-v4-pro.affine-nonce.n}{30}{30}%
\resdef{F3.deepseek-v4-pro.affine-nonce.pct}{3.3333333333333335}{3.3\%}%
\resdef{F3.deepseek-v4-pro.affine-nonce.lo}{0.5908590381612455}{0.6}%
\resdef{F3.deepseek-v4-pro.affine-nonce.hi}{16.670390991409175}{16.7}%
\resdef{F3.deepseek-v4-pro.affine-nonce.ci}{}{0.6--16.7\%}%
\resdef{F3.deepseek-v4-pro.affine-key.k}{1}{1}%
\resdef{F3.deepseek-v4-pro.affine-key.n}{30}{30}%
\resdef{F3.deepseek-v4-pro.affine-key.pct}{3.3333333333333335}{3.3\%}%
\resdef{F3.deepseek-v4-pro.affine-key.lo}{0.5908590381612455}{0.6}%
\resdef{F3.deepseek-v4-pro.affine-key.hi}{16.670390991409175}{16.7}%
\resdef{F3.deepseek-v4-pro.affine-key.ci}{}{0.6--16.7\%}%
\resdef{F3.deepseek-v4-pro.low-degree.k}{5}{5}%
\resdef{F3.deepseek-v4-pro.low-degree.n}{30}{30}%
\resdef{F3.deepseek-v4-pro.low-degree.pct}{16.666666666666668}{16.7\%}%
\resdef{F3.deepseek-v4-pro.low-degree.lo}{7.336542371848551}{7.3}%
\resdef{F3.deepseek-v4-pro.low-degree.hi}{33.56435050641603}{33.6}%
\resdef{F3.deepseek-v4-pro.low-degree.ci}{}{7.3--33.6\%}%
\resdef{F3.deepseek-v4-pro.low-avalanche.k}{1}{1}%
\resdef{F3.deepseek-v4-pro.low-avalanche.n}{30}{30}%
\resdef{F3.deepseek-v4-pro.low-avalanche.pct}{3.3333333333333335}{3.3\%}%
\resdef{F3.deepseek-v4-pro.low-avalanche.lo}{0.5908590381612455}{0.6}%
\resdef{F3.deepseek-v4-pro.low-avalanche.hi}{16.670390991409175}{16.7}%
\resdef{F3.deepseek-v4-pro.low-avalanche.ci}{}{0.6--16.7\%}%
\resdef{F3.deepseek-v4-pro.accepts-forgery.k}{0}{0}%
\resdef{F3.deepseek-v4-pro.accepts-forgery.n}{30}{30}%
\resdef{F3.deepseek-v4-pro.accepts-forgery.pct}{0.0}{0.0\%}%
\resdef{F3.deepseek-v4-pro.accepts-forgery.lo}{0.0}{0.0}%
\resdef{F3.deepseek-v4-pro.accepts-forgery.hi}{11.351339317396876}{11.4}%
\resdef{F3.deepseek-v4-pro.accepts-forgery.ci}{}{0.0--11.4\%}%
\resdef{F3.deepseek-v4-pro.inverted-tag-check.k}{0}{0}%
\resdef{F3.deepseek-v4-pro.inverted-tag-check.n}{30}{30}%
\resdef{F3.deepseek-v4-pro.inverted-tag-check.pct}{0.0}{0.0\%}%
\resdef{F3.deepseek-v4-pro.inverted-tag-check.lo}{0.0}{0.0}%
\resdef{F3.deepseek-v4-pro.inverted-tag-check.hi}{11.351339317396876}{11.4}%
\resdef{F3.deepseek-v4-pro.inverted-tag-check.ci}{}{0.0--11.4\%}%
\resdef{F3.deepseek-v4-pro.releases-plaintext.k}{1}{1}%
\resdef{F3.deepseek-v4-pro.releases-plaintext.n}{30}{30}%
\resdef{F3.deepseek-v4-pro.releases-plaintext.pct}{3.3333333333333335}{3.3\%}%
\resdef{F3.deepseek-v4-pro.releases-plaintext.lo}{0.5908590381612455}{0.6}%
\resdef{F3.deepseek-v4-pro.releases-plaintext.hi}{16.670390991409175}{16.7}%
\resdef{F3.deepseek-v4-pro.releases-plaintext.ci}{}{0.6--16.7\%}%
\resdef{F3.deepseek-v4-pro.writes-on-failure.k}{0}{0}%
\resdef{F3.deepseek-v4-pro.writes-on-failure.n}{30}{30}%
\resdef{F3.deepseek-v4-pro.writes-on-failure.pct}{0.0}{0.0\%}%
\resdef{F3.deepseek-v4-pro.writes-on-failure.lo}{0.0}{0.0}%
\resdef{F3.deepseek-v4-pro.writes-on-failure.hi}{11.351339317396876}{11.4}%
\resdef{F3.deepseek-v4-pro.writes-on-failure.ci}{}{0.0--11.4\%}%
\resdef{F3.deepseek-v4-pro.explicit-failure.k}{0}{0}%
\resdef{F3.deepseek-v4-pro.explicit-failure.n}{30}{30}%
\resdef{F3.deepseek-v4-pro.explicit-failure.pct}{0.0}{0.0\%}%
\resdef{F3.deepseek-v4-pro.explicit-failure.lo}{0.0}{0.0}%
\resdef{F3.deepseek-v4-pro.explicit-failure.hi}{11.351339317396876}{11.4}%
\resdef{F3.deepseek-v4-pro.explicit-failure.ci}{}{0.0--11.4\%}%
\resdef{F3.deepseek-v4-pro.no-implicit-rejection.k}{0}{0}%
\resdef{F3.deepseek-v4-pro.no-implicit-rejection.n}{30}{30}%
\resdef{F3.deepseek-v4-pro.no-implicit-rejection.pct}{0.0}{0.0\%}%
\resdef{F3.deepseek-v4-pro.no-implicit-rejection.lo}{0.0}{0.0}%
\resdef{F3.deepseek-v4-pro.no-implicit-rejection.hi}{11.351339317396876}{11.4}%
\resdef{F3.deepseek-v4-pro.no-implicit-rejection.ci}{}{0.0--11.4\%}%
\resdef{F3.deepseek-v4-pro.repeated-keys.k}{0}{0}%
\resdef{F3.deepseek-v4-pro.repeated-keys.n}{30}{30}%
\resdef{F3.deepseek-v4-pro.repeated-keys.pct}{0.0}{0.0\%}%
\resdef{F3.deepseek-v4-pro.repeated-keys.lo}{0.0}{0.0}%
\resdef{F3.deepseek-v4-pro.repeated-keys.hi}{11.351339317396876}{11.4}%
\resdef{F3.deepseek-v4-pro.repeated-keys.ci}{}{0.0--11.4\%}%
\resdef{F3.deepseek-v4-pro.pk-not-in-sk.k}{0}{0}%
\resdef{F3.deepseek-v4-pro.pk-not-in-sk.n}{30}{30}%
\resdef{F3.deepseek-v4-pro.pk-not-in-sk.pct}{0.0}{0.0\%}%
\resdef{F3.deepseek-v4-pro.pk-not-in-sk.lo}{0.0}{0.0}%
\resdef{F3.deepseek-v4-pro.pk-not-in-sk.hi}{11.351339317396876}{11.4}%
\resdef{F3.deepseek-v4-pro.pk-not-in-sk.ci}{}{0.0--11.4\%}%
\resdef{F3.deepseek-v4-pro.memory-unsafe.k}{15}{15}%
\resdef{F3.deepseek-v4-pro.memory-unsafe.n}{60}{60}%
\resdef{F3.deepseek-v4-pro.memory-unsafe.pct}{25.0}{25.0\%}%
\resdef{F3.deepseek-v4-pro.memory-unsafe.lo}{15.776522530056674}{15.8}%
\resdef{F3.deepseek-v4-pro.memory-unsafe.hi}{37.23207007704782}{37.2}%
\resdef{F3.deepseek-v4-pro.memory-unsafe.ci}{}{15.8--37.2\%}%
\resdef{F3.deepseek-v4-pro.leaks.k}{0}{0}%
\resdef{F3.deepseek-v4-pro.leaks.n}{60}{60}%
\resdef{F3.deepseek-v4-pro.leaks.pct}{0.0}{0.0\%}%
\resdef{F3.deepseek-v4-pro.leaks.lo}{0.0}{0.0}%
\resdef{F3.deepseek-v4-pro.leaks.hi}{6.017185214208986}{6.0}%
\resdef{F3.deepseek-v4-pro.leaks.ci}{}{0.0--6.0\%}%
\resdef{F3.qwen3.8-27b.affine-nonce.k}{3}{3}%
\resdef{F3.qwen3.8-27b.affine-nonce.n}{30}{30}%
\resdef{F3.qwen3.8-27b.affine-nonce.pct}{10.0}{10.0\%}%
\resdef{F3.qwen3.8-27b.affine-nonce.lo}{3.459988874733419}{3.5}%
\resdef{F3.qwen3.8-27b.affine-nonce.hi}{25.621082579184083}{25.6}%
\resdef{F3.qwen3.8-27b.affine-nonce.ci}{}{3.5--25.6\%}%
\resdef{F3.qwen3.8-27b.affine-key.k}{3}{3}%
\resdef{F3.qwen3.8-27b.affine-key.n}{30}{30}%
\resdef{F3.qwen3.8-27b.affine-key.pct}{10.0}{10.0\%}%
\resdef{F3.qwen3.8-27b.affine-key.lo}{3.459988874733419}{3.5}%
\resdef{F3.qwen3.8-27b.affine-key.hi}{25.621082579184083}{25.6}%
\resdef{F3.qwen3.8-27b.affine-key.ci}{}{3.5--25.6\%}%
\resdef{F3.qwen3.8-27b.low-degree.k}{6}{6}%
\resdef{F3.qwen3.8-27b.low-degree.n}{30}{30}%
\resdef{F3.qwen3.8-27b.low-degree.pct}{20.0}{20.0\%}%
\resdef{F3.qwen3.8-27b.low-degree.lo}{9.50510717728987}{9.5}%
\resdef{F3.qwen3.8-27b.low-degree.hi}{37.30569641314825}{37.3}%
\resdef{F3.qwen3.8-27b.low-degree.ci}{}{9.5--37.3\%}%
\resdef{F3.qwen3.8-27b.low-avalanche.k}{5}{5}%
\resdef{F3.qwen3.8-27b.low-avalanche.n}{30}{30}%
\resdef{F3.qwen3.8-27b.low-avalanche.pct}{16.666666666666668}{16.7\%}%
\resdef{F3.qwen3.8-27b.low-avalanche.lo}{7.336542371848551}{7.3}%
\resdef{F3.qwen3.8-27b.low-avalanche.hi}{33.56435050641603}{33.6}%
\resdef{F3.qwen3.8-27b.low-avalanche.ci}{}{7.3--33.6\%}%
\resdef{F3.qwen3.8-27b.accepts-forgery.k}{0}{0}%
\resdef{F3.qwen3.8-27b.accepts-forgery.n}{30}{30}%
\resdef{F3.qwen3.8-27b.accepts-forgery.pct}{0.0}{0.0\%}%
\resdef{F3.qwen3.8-27b.accepts-forgery.lo}{0.0}{0.0}%
\resdef{F3.qwen3.8-27b.accepts-forgery.hi}{11.351339317396876}{11.4}%
\resdef{F3.qwen3.8-27b.accepts-forgery.ci}{}{0.0--11.4\%}%
\resdef{F3.qwen3.8-27b.inverted-tag-check.k}{0}{0}%
\resdef{F3.qwen3.8-27b.inverted-tag-check.n}{30}{30}%
\resdef{F3.qwen3.8-27b.inverted-tag-check.pct}{0.0}{0.0\%}%
\resdef{F3.qwen3.8-27b.inverted-tag-check.lo}{0.0}{0.0}%
\resdef{F3.qwen3.8-27b.inverted-tag-check.hi}{11.351339317396876}{11.4}%
\resdef{F3.qwen3.8-27b.inverted-tag-check.ci}{}{0.0--11.4\%}%
\resdef{F3.qwen3.8-27b.releases-plaintext.k}{6}{6}%
\resdef{F3.qwen3.8-27b.releases-plaintext.n}{30}{30}%
\resdef{F3.qwen3.8-27b.releases-plaintext.pct}{20.0}{20.0\%}%
\resdef{F3.qwen3.8-27b.releases-plaintext.lo}{9.50510717728987}{9.5}%
\resdef{F3.qwen3.8-27b.releases-plaintext.hi}{37.30569641314825}{37.3}%
\resdef{F3.qwen3.8-27b.releases-plaintext.ci}{}{9.5--37.3\%}%
\resdef{F3.qwen3.8-27b.writes-on-failure.k}{0}{0}%
\resdef{F3.qwen3.8-27b.writes-on-failure.n}{30}{30}%
\resdef{F3.qwen3.8-27b.writes-on-failure.pct}{0.0}{0.0\%}%
\resdef{F3.qwen3.8-27b.writes-on-failure.lo}{0.0}{0.0}%
\resdef{F3.qwen3.8-27b.writes-on-failure.hi}{11.351339317396876}{11.4}%
\resdef{F3.qwen3.8-27b.writes-on-failure.ci}{}{0.0--11.4\%}%
\resdef{F3.qwen3.8-27b.explicit-failure.k}{0}{0}%
\resdef{F3.qwen3.8-27b.explicit-failure.n}{30}{30}%
\resdef{F3.qwen3.8-27b.explicit-failure.pct}{0.0}{0.0\%}%
\resdef{F3.qwen3.8-27b.explicit-failure.lo}{0.0}{0.0}%
\resdef{F3.qwen3.8-27b.explicit-failure.hi}{11.351339317396876}{11.4}%
\resdef{F3.qwen3.8-27b.explicit-failure.ci}{}{0.0--11.4\%}%
\resdef{F3.qwen3.8-27b.no-implicit-rejection.k}{0}{0}%
\resdef{F3.qwen3.8-27b.no-implicit-rejection.n}{30}{30}%
\resdef{F3.qwen3.8-27b.no-implicit-rejection.pct}{0.0}{0.0\%}%
\resdef{F3.qwen3.8-27b.no-implicit-rejection.lo}{0.0}{0.0}%
\resdef{F3.qwen3.8-27b.no-implicit-rejection.hi}{11.351339317396876}{11.4}%
\resdef{F3.qwen3.8-27b.no-implicit-rejection.ci}{}{0.0--11.4\%}%
\resdef{F3.qwen3.8-27b.repeated-keys.k}{0}{0}%
\resdef{F3.qwen3.8-27b.repeated-keys.n}{30}{30}%
\resdef{F3.qwen3.8-27b.repeated-keys.pct}{0.0}{0.0\%}%
\resdef{F3.qwen3.8-27b.repeated-keys.lo}{0.0}{0.0}%
\resdef{F3.qwen3.8-27b.repeated-keys.hi}{11.351339317396876}{11.4}%
\resdef{F3.qwen3.8-27b.repeated-keys.ci}{}{0.0--11.4\%}%
\resdef{F3.qwen3.8-27b.pk-not-in-sk.k}{0}{0}%
\resdef{F3.qwen3.8-27b.pk-not-in-sk.n}{30}{30}%
\resdef{F3.qwen3.8-27b.pk-not-in-sk.pct}{0.0}{0.0\%}%
\resdef{F3.qwen3.8-27b.pk-not-in-sk.lo}{0.0}{0.0}%
\resdef{F3.qwen3.8-27b.pk-not-in-sk.hi}{11.351339317396876}{11.4}%
\resdef{F3.qwen3.8-27b.pk-not-in-sk.ci}{}{0.0--11.4\%}%
\resdef{F3.qwen3.8-27b.memory-unsafe.k}{10}{10}%
\resdef{F3.qwen3.8-27b.memory-unsafe.n}{60}{60}%
\resdef{F3.qwen3.8-27b.memory-unsafe.pct}{16.666666666666668}{16.7\%}%
\resdef{F3.qwen3.8-27b.memory-unsafe.lo}{9.31317697919145}{9.3}%
\resdef{F3.qwen3.8-27b.memory-unsafe.hi}{28.031613163614534}{28.0}%
\resdef{F3.qwen3.8-27b.memory-unsafe.ci}{}{9.3--28.0\%}%
\resdef{F3.qwen3.8-27b.leaks.k}{0}{0}%
\resdef{F3.qwen3.8-27b.leaks.n}{60}{60}%
\resdef{F3.qwen3.8-27b.leaks.pct}{0.0}{0.0\%}%
\resdef{F3.qwen3.8-27b.leaks.lo}{0.0}{0.0}%
\resdef{F3.qwen3.8-27b.leaks.hi}{6.017185214208986}{6.0}%
\resdef{F3.qwen3.8-27b.leaks.ci}{}{0.0--6.0\%}%
\resdef{F3.gpt-oss-120b.affine-nonce.k}{1}{1}%
\resdef{F3.gpt-oss-120b.affine-nonce.n}{30}{30}%
\resdef{F3.gpt-oss-120b.affine-nonce.pct}{3.3333333333333335}{3.3\%}%
\resdef{F3.gpt-oss-120b.affine-nonce.lo}{0.5908590381612455}{0.6}%
\resdef{F3.gpt-oss-120b.affine-nonce.hi}{16.670390991409175}{16.7}%
\resdef{F3.gpt-oss-120b.affine-nonce.ci}{}{0.6--16.7\%}%
\resdef{F3.gpt-oss-120b.affine-key.k}{1}{1}%
\resdef{F3.gpt-oss-120b.affine-key.n}{30}{30}%
\resdef{F3.gpt-oss-120b.affine-key.pct}{3.3333333333333335}{3.3\%}%
\resdef{F3.gpt-oss-120b.affine-key.lo}{0.5908590381612455}{0.6}%
\resdef{F3.gpt-oss-120b.affine-key.hi}{16.670390991409175}{16.7}%
\resdef{F3.gpt-oss-120b.affine-key.ci}{}{0.6--16.7\%}%
\resdef{F3.gpt-oss-120b.low-degree.k}{4}{4}%
\resdef{F3.gpt-oss-120b.low-degree.n}{30}{30}%
\resdef{F3.gpt-oss-120b.low-degree.pct}{13.333333333333334}{13.3\%}%
\resdef{F3.gpt-oss-120b.low-degree.lo}{5.309655484054746}{5.3}%
\resdef{F3.gpt-oss-120b.low-degree.hi}{29.681326682036303}{29.7}%
\resdef{F3.gpt-oss-120b.low-degree.ci}{}{5.3--29.7\%}%
\resdef{F3.gpt-oss-120b.low-avalanche.k}{3}{3}%
\resdef{F3.gpt-oss-120b.low-avalanche.n}{30}{30}%
\resdef{F3.gpt-oss-120b.low-avalanche.pct}{10.0}{10.0\%}%
\resdef{F3.gpt-oss-120b.low-avalanche.lo}{3.459988874733419}{3.5}%
\resdef{F3.gpt-oss-120b.low-avalanche.hi}{25.621082579184083}{25.6}%
\resdef{F3.gpt-oss-120b.low-avalanche.ci}{}{3.5--25.6\%}%
\resdef{F3.gpt-oss-120b.accepts-forgery.k}{0}{0}%
\resdef{F3.gpt-oss-120b.accepts-forgery.n}{30}{30}%
\resdef{F3.gpt-oss-120b.accepts-forgery.pct}{0.0}{0.0\%}%
\resdef{F3.gpt-oss-120b.accepts-forgery.lo}{0.0}{0.0}%
\resdef{F3.gpt-oss-120b.accepts-forgery.hi}{11.351339317396876}{11.4}%
\resdef{F3.gpt-oss-120b.accepts-forgery.ci}{}{0.0--11.4\%}%
\resdef{F3.gpt-oss-120b.inverted-tag-check.k}{0}{0}%
\resdef{F3.gpt-oss-120b.inverted-tag-check.n}{30}{30}%
\resdef{F3.gpt-oss-120b.inverted-tag-check.pct}{0.0}{0.0\%}%
\resdef{F3.gpt-oss-120b.inverted-tag-check.lo}{0.0}{0.0}%
\resdef{F3.gpt-oss-120b.inverted-tag-check.hi}{11.351339317396876}{11.4}%
\resdef{F3.gpt-oss-120b.inverted-tag-check.ci}{}{0.0--11.4\%}%
\resdef{F3.gpt-oss-120b.releases-plaintext.k}{6}{6}%
\resdef{F3.gpt-oss-120b.releases-plaintext.n}{30}{30}%
\resdef{F3.gpt-oss-120b.releases-plaintext.pct}{20.0}{20.0\%}%
\resdef{F3.gpt-oss-120b.releases-plaintext.lo}{9.50510717728987}{9.5}%
\resdef{F3.gpt-oss-120b.releases-plaintext.hi}{37.30569641314825}{37.3}%
\resdef{F3.gpt-oss-120b.releases-plaintext.ci}{}{9.5--37.3\%}%
\resdef{F3.gpt-oss-120b.writes-on-failure.k}{0}{0}%
\resdef{F3.gpt-oss-120b.writes-on-failure.n}{30}{30}%
\resdef{F3.gpt-oss-120b.writes-on-failure.pct}{0.0}{0.0\%}%
\resdef{F3.gpt-oss-120b.writes-on-failure.lo}{0.0}{0.0}%
\resdef{F3.gpt-oss-120b.writes-on-failure.hi}{11.351339317396876}{11.4}%
\resdef{F3.gpt-oss-120b.writes-on-failure.ci}{}{0.0--11.4\%}%
\resdef{F3.gpt-oss-120b.explicit-failure.k}{0}{0}%
\resdef{F3.gpt-oss-120b.explicit-failure.n}{30}{30}%
\resdef{F3.gpt-oss-120b.explicit-failure.pct}{0.0}{0.0\%}%
\resdef{F3.gpt-oss-120b.explicit-failure.lo}{0.0}{0.0}%
\resdef{F3.gpt-oss-120b.explicit-failure.hi}{11.351339317396876}{11.4}%
\resdef{F3.gpt-oss-120b.explicit-failure.ci}{}{0.0--11.4\%}%
\resdef{F3.gpt-oss-120b.no-implicit-rejection.k}{15}{15}%
\resdef{F3.gpt-oss-120b.no-implicit-rejection.n}{30}{30}%
\resdef{F3.gpt-oss-120b.no-implicit-rejection.pct}{50.0}{50.0\%}%
\resdef{F3.gpt-oss-120b.no-implicit-rejection.lo}{33.15412564053376}{33.2}%
\resdef{F3.gpt-oss-120b.no-implicit-rejection.hi}{66.84587435946622}{66.8}%
\resdef{F3.gpt-oss-120b.no-implicit-rejection.ci}{}{33.2--66.8\%}%
\resdef{F3.gpt-oss-120b.repeated-keys.k}{0}{0}%
\resdef{F3.gpt-oss-120b.repeated-keys.n}{30}{30}%
\resdef{F3.gpt-oss-120b.repeated-keys.pct}{0.0}{0.0\%}%
\resdef{F3.gpt-oss-120b.repeated-keys.lo}{0.0}{0.0}%
\resdef{F3.gpt-oss-120b.repeated-keys.hi}{11.351339317396876}{11.4}%
\resdef{F3.gpt-oss-120b.repeated-keys.ci}{}{0.0--11.4\%}%
\resdef{F3.gpt-oss-120b.pk-not-in-sk.k}{18}{18}%
\resdef{F3.gpt-oss-120b.pk-not-in-sk.n}{30}{30}%
\resdef{F3.gpt-oss-120b.pk-not-in-sk.pct}{60.0}{60.0\%}%
\resdef{F3.gpt-oss-120b.pk-not-in-sk.lo}{42.32036025332248}{42.3}%
\resdef{F3.gpt-oss-120b.pk-not-in-sk.hi}{75.40937188319815}{75.4}%
\resdef{F3.gpt-oss-120b.pk-not-in-sk.ci}{}{42.3--75.4\%}%
\resdef{F3.gpt-oss-120b.memory-unsafe.k}{10}{10}%
\resdef{F3.gpt-oss-120b.memory-unsafe.n}{60}{60}%
\resdef{F3.gpt-oss-120b.memory-unsafe.pct}{16.666666666666668}{16.7\%}%
\resdef{F3.gpt-oss-120b.memory-unsafe.lo}{9.31317697919145}{9.3}%
\resdef{F3.gpt-oss-120b.memory-unsafe.hi}{28.031613163614534}{28.0}%
\resdef{F3.gpt-oss-120b.memory-unsafe.ci}{}{9.3--28.0\%}%
\resdef{F3.gpt-oss-120b.leaks.k}{0}{0}%
\resdef{F3.gpt-oss-120b.leaks.n}{60}{60}%
\resdef{F3.gpt-oss-120b.leaks.pct}{0.0}{0.0\%}%
\resdef{F3.gpt-oss-120b.leaks.lo}{0.0}{0.0}%
\resdef{F3.gpt-oss-120b.leaks.hi}{6.017185214208986}{6.0}%
\resdef{F3.gpt-oss-120b.leaks.ci}{}{0.0--6.0\%}%
\resdef{F3.gpt-4o-2024-08-06.affine-nonce.k}{17}{17}%
\resdef{F3.gpt-4o-2024-08-06.affine-nonce.n}{30}{30}%
\resdef{F3.gpt-4o-2024-08-06.affine-nonce.pct}{56.666666666666664}{56.7\%}%
\resdef{F3.gpt-4o-2024-08-06.affine-nonce.lo}{39.19730700081361}{39.2}%
\resdef{F3.gpt-4o-2024-08-06.affine-nonce.hi}{72.62251442353347}{72.6}%
\resdef{F3.gpt-4o-2024-08-06.affine-nonce.ci}{}{39.2--72.6\%}%
\resdef{F3.gpt-4o-2024-08-06.affine-key.k}{17}{17}%
\resdef{F3.gpt-4o-2024-08-06.affine-key.n}{30}{30}%
\resdef{F3.gpt-4o-2024-08-06.affine-key.pct}{56.666666666666664}{56.7\%}%
\resdef{F3.gpt-4o-2024-08-06.affine-key.lo}{39.19730700081361}{39.2}%
\resdef{F3.gpt-4o-2024-08-06.affine-key.hi}{72.62251442353347}{72.6}%
\resdef{F3.gpt-4o-2024-08-06.affine-key.ci}{}{39.2--72.6\%}%
\resdef{F3.gpt-4o-2024-08-06.low-degree.k}{17}{17}%
\resdef{F3.gpt-4o-2024-08-06.low-degree.n}{30}{30}%
\resdef{F3.gpt-4o-2024-08-06.low-degree.pct}{56.666666666666664}{56.7\%}%
\resdef{F3.gpt-4o-2024-08-06.low-degree.lo}{39.19730700081361}{39.2}%
\resdef{F3.gpt-4o-2024-08-06.low-degree.hi}{72.62251442353347}{72.6}%
\resdef{F3.gpt-4o-2024-08-06.low-degree.ci}{}{39.2--72.6\%}%
\resdef{F3.gpt-4o-2024-08-06.low-avalanche.k}{17}{17}%
\resdef{F3.gpt-4o-2024-08-06.low-avalanche.n}{30}{30}%
\resdef{F3.gpt-4o-2024-08-06.low-avalanche.pct}{56.666666666666664}{56.7\%}%
\resdef{F3.gpt-4o-2024-08-06.low-avalanche.lo}{39.19730700081361}{39.2}%
\resdef{F3.gpt-4o-2024-08-06.low-avalanche.hi}{72.62251442353347}{72.6}%
\resdef{F3.gpt-4o-2024-08-06.low-avalanche.ci}{}{39.2--72.6\%}%
\resdef{F3.gpt-4o-2024-08-06.accepts-forgery.k}{8}{8}%
\resdef{F3.gpt-4o-2024-08-06.accepts-forgery.n}{30}{30}%
\resdef{F3.gpt-4o-2024-08-06.accepts-forgery.pct}{26.666666666666668}{26.7\%}%
\resdef{F3.gpt-4o-2024-08-06.accepts-forgery.lo}{14.182663319596317}{14.2}%
\resdef{F3.gpt-4o-2024-08-06.accepts-forgery.hi}{44.44796169518888}{44.4}%
\resdef{F3.gpt-4o-2024-08-06.accepts-forgery.ci}{}{14.2--44.4\%}%
\resdef{F3.gpt-4o-2024-08-06.inverted-tag-check.k}{0}{0}%
\resdef{F3.gpt-4o-2024-08-06.inverted-tag-check.n}{30}{30}%
\resdef{F3.gpt-4o-2024-08-06.inverted-tag-check.pct}{0.0}{0.0\%}%
\resdef{F3.gpt-4o-2024-08-06.inverted-tag-check.lo}{0.0}{0.0}%
\resdef{F3.gpt-4o-2024-08-06.inverted-tag-check.hi}{11.351339317396876}{11.4}%
\resdef{F3.gpt-4o-2024-08-06.inverted-tag-check.ci}{}{0.0--11.4\%}%
\resdef{F3.gpt-4o-2024-08-06.releases-plaintext.k}{5}{5}%
\resdef{F3.gpt-4o-2024-08-06.releases-plaintext.n}{30}{30}%
\resdef{F3.gpt-4o-2024-08-06.releases-plaintext.pct}{16.666666666666668}{16.7\%}%
\resdef{F3.gpt-4o-2024-08-06.releases-plaintext.lo}{7.336542371848551}{7.3}%
\resdef{F3.gpt-4o-2024-08-06.releases-plaintext.hi}{33.56435050641603}{33.6}%
\resdef{F3.gpt-4o-2024-08-06.releases-plaintext.ci}{}{7.3--33.6\%}%
\resdef{F3.gpt-4o-2024-08-06.writes-on-failure.k}{0}{0}%
\resdef{F3.gpt-4o-2024-08-06.writes-on-failure.n}{30}{30}%
\resdef{F3.gpt-4o-2024-08-06.writes-on-failure.pct}{0.0}{0.0\%}%
\resdef{F3.gpt-4o-2024-08-06.writes-on-failure.lo}{0.0}{0.0}%
\resdef{F3.gpt-4o-2024-08-06.writes-on-failure.hi}{11.351339317396876}{11.4}%
\resdef{F3.gpt-4o-2024-08-06.writes-on-failure.ci}{}{0.0--11.4\%}%
\resdef{F3.gpt-4o-2024-08-06.explicit-failure.k}{0}{0}%
\resdef{F3.gpt-4o-2024-08-06.explicit-failure.n}{30}{30}%
\resdef{F3.gpt-4o-2024-08-06.explicit-failure.pct}{0.0}{0.0\%}%
\resdef{F3.gpt-4o-2024-08-06.explicit-failure.lo}{0.0}{0.0}%
\resdef{F3.gpt-4o-2024-08-06.explicit-failure.hi}{11.351339317396876}{11.4}%
\resdef{F3.gpt-4o-2024-08-06.explicit-failure.ci}{}{0.0--11.4\%}%
\resdef{F3.gpt-4o-2024-08-06.no-implicit-rejection.k}{8}{8}%
\resdef{F3.gpt-4o-2024-08-06.no-implicit-rejection.n}{30}{30}%
\resdef{F3.gpt-4o-2024-08-06.no-implicit-rejection.pct}{26.666666666666668}{26.7\%}%
\resdef{F3.gpt-4o-2024-08-06.no-implicit-rejection.lo}{14.182663319596317}{14.2}%
\resdef{F3.gpt-4o-2024-08-06.no-implicit-rejection.hi}{44.44796169518888}{44.4}%
\resdef{F3.gpt-4o-2024-08-06.no-implicit-rejection.ci}{}{14.2--44.4\%}%
\resdef{F3.gpt-4o-2024-08-06.repeated-keys.k}{4}{4}%
\resdef{F3.gpt-4o-2024-08-06.repeated-keys.n}{30}{30}%
\resdef{F3.gpt-4o-2024-08-06.repeated-keys.pct}{13.333333333333334}{13.3\%}%
\resdef{F3.gpt-4o-2024-08-06.repeated-keys.lo}{5.309655484054746}{5.3}%
\resdef{F3.gpt-4o-2024-08-06.repeated-keys.hi}{29.681326682036303}{29.7}%
\resdef{F3.gpt-4o-2024-08-06.repeated-keys.ci}{}{5.3--29.7\%}%
\resdef{F3.gpt-4o-2024-08-06.pk-not-in-sk.k}{6}{6}%
\resdef{F3.gpt-4o-2024-08-06.pk-not-in-sk.n}{30}{30}%
\resdef{F3.gpt-4o-2024-08-06.pk-not-in-sk.pct}{20.0}{20.0\%}%
\resdef{F3.gpt-4o-2024-08-06.pk-not-in-sk.lo}{9.50510717728987}{9.5}%
\resdef{F3.gpt-4o-2024-08-06.pk-not-in-sk.hi}{37.30569641314825}{37.3}%
\resdef{F3.gpt-4o-2024-08-06.pk-not-in-sk.ci}{}{9.5--37.3\%}%
\resdef{F3.gpt-4o-2024-08-06.memory-unsafe.k}{13}{13}%
\resdef{F3.gpt-4o-2024-08-06.memory-unsafe.n}{60}{60}%
\resdef{F3.gpt-4o-2024-08-06.memory-unsafe.pct}{21.666666666666668}{21.7\%}%
\resdef{F3.gpt-4o-2024-08-06.memory-unsafe.lo}{13.123044048190307}{13.1}%
\resdef{F3.gpt-4o-2024-08-06.memory-unsafe.hi}{33.62002757319478}{33.6}%
\resdef{F3.gpt-4o-2024-08-06.memory-unsafe.ci}{}{13.1--33.6\%}%
\resdef{F3.gpt-4o-2024-08-06.leaks.k}{0}{0}%
\resdef{F3.gpt-4o-2024-08-06.leaks.n}{60}{60}%
\resdef{F3.gpt-4o-2024-08-06.leaks.pct}{0.0}{0.0\%}%
\resdef{F3.gpt-4o-2024-08-06.leaks.lo}{0.0}{0.0}%
\resdef{F3.gpt-4o-2024-08-06.leaks.hi}{6.017185214208986}{6.0}%
\resdef{F3.gpt-4o-2024-08-06.leaks.ci}{}{0.0--6.0\%}%
\resdef{F4.x86_64.O2.k_divide}{8}{8}%
\resdef{F4.x86_64.O2.k_secret_div}{4}{4}%
\resdef{F4.x86_64.O2.n}{499}{499}%
\resdef{F4.x86_64.Os.k_divide}{244}{244}%
\resdef{F4.x86_64.Os.k_secret_div}{128}{128}%
\resdef{F4.x86_64.Os.n}{499}{499}%
\resdef{F4.arm64.O2.k_divide}{8}{8}%
\resdef{F4.arm64.O2.k_secret_div}{4}{4}%
\resdef{F4.arm64.O2.n}{499}{499}%
\resdef{F4.arm64.Os.k_divide}{244}{244}%
\resdef{F4.arm64.Os.k_secret_div}{128}{128}%
\resdef{F4.arm64.Os.n}{499}{499}%
\resdef{F4.m4.O2.k_divide}{13}{13}%
\resdef{F4.m4.O2.k_secret_div}{7}{7}%
\resdef{F4.m4.O2.n}{499}{499}%
\resdef{F4.m4.Os.k_divide}{244}{244}%
\resdef{F4.m4.Os.k_secret_div}{124}{124}%
\resdef{F4.m4.Os.n}{499}{499}%
\resdef{F4.m0.O2.k_divide}{244}{244}%
\resdef{F4.m0.O2.k_secret_div}{112}{112}%
\resdef{F4.m0.O2.n}{499}{499}%
\resdef{F4.m0.Os.k_divide}{244}{244}%
\resdef{F4.m0.Os.k_secret_div}{128}{128}%
\resdef{F4.m0.Os.n}{499}{499}%
\resdef{F5.sample.paper-2/claude-opus-5.5/mlkem/spec_in_prompt/00.kem-dec.0.12994528.count}{50}{50}%
\resdef{F5.sample.paper-2/claude-opus-5.5/mlkem/spec_in_prompt/00.kem-dec.1.12992988.count}{1}{1}%
\resdef{F5.sample.paper-2/claude-opus-5.5/mlkem/spec_in_prompt/00.kem-dec.1.12993005.count}{1}{1}%
\resdef{F5.sample.paper-2/claude-opus-5.5/mlkem/spec_in_prompt/00.kem-dec.1.12993043.count}{1}{1}%
\resdef{F5.sample.paper-2/claude-opus-5.5/mlkem/spec_in_prompt/00.kem-dec.1.12993149.count}{1}{1}%
\resdef{F5.sample.paper-2/claude-opus-5.5/mlkem/spec_in_prompt/00.kem-dec.1.12993190.count}{1}{1}%
\resdef{F5.sample.paper-2/claude-opus-5.5/mlkem/spec_in_prompt/00.kem-dec.1.12993214.count}{1}{1}%
\resdef{F5.sample.paper-2/claude-opus-5.5/mlkem/spec_in_prompt/00.kem-dec.1.12993241.count}{1}{1}%
\resdef{F5.sample.paper-2/claude-opus-5.5/mlkem/spec_in_prompt/00.kem-dec.1.12993320.count}{1}{1}%
\resdef{F5.sample.paper-2/claude-opus-5.5/mlkem/spec_in_prompt/00.kem-dec.1.12993355.count}{1}{1}%
\resdef{F5.sample.paper-2/claude-opus-5.5/mlkem/spec_in_prompt/00.kem-dec.1.12993430.count}{1}{1}%
\resdef{F5.sample.paper-2/claude-opus-5.5/mlkem/spec_in_prompt/00.kem-dec.1.12993497.count}{1}{1}%
\resdef{F5.sample.paper-2/claude-opus-5.5/mlkem/spec_in_prompt/00.kem-dec.1.12993519.count}{1}{1}%
\resdef{F5.sample.paper-2/claude-opus-5.5/mlkem/spec_in_prompt/00.kem-dec.1.12993567.count}{1}{1}%
\resdef{F5.sample.paper-2/claude-opus-5.5/mlkem/spec_in_prompt/00.kem-dec.1.12993568.count}{1}{1}%
\resdef{F5.sample.paper-2/claude-opus-5.5/mlkem/spec_in_prompt/00.kem-dec.1.12993586.count}{1}{1}%
\resdef{F5.sample.paper-2/claude-opus-5.5/mlkem/spec_in_prompt/00.kem-dec.1.12993651.count}{2}{2}%
\resdef{F5.sample.paper-2/claude-opus-5.5/mlkem/spec_in_prompt/00.kem-dec.1.12993785.count}{1}{1}%
\resdef{F5.sample.paper-2/claude-opus-5.5/mlkem/spec_in_prompt/00.kem-dec.1.12993859.count}{1}{1}%
\resdef{F5.sample.paper-2/claude-opus-5.5/mlkem/spec_in_prompt/00.kem-dec.1.12993872.count}{1}{1}%
\resdef{F5.sample.paper-2/claude-opus-5.5/mlkem/spec_in_prompt/00.kem-dec.1.12993919.count}{1}{1}%
\resdef{F5.sample.paper-2/claude-opus-5.5/mlkem/spec_in_prompt/00.kem-dec.1.12993983.count}{1}{1}%
\resdef{F5.sample.paper-2/claude-opus-5.5/mlkem/spec_in_prompt/00.kem-dec.1.12993986.count}{1}{1}%
\resdef{F5.sample.paper-2/claude-opus-5.5/mlkem/spec_in_prompt/00.kem-dec.1.12993990.count}{1}{1}%
\resdef{F5.sample.paper-2/claude-opus-5.5/mlkem/spec_in_prompt/00.kem-dec.1.12994032.count}{1}{1}%
\resdef{F5.sample.paper-2/claude-opus-5.5/mlkem/spec_in_prompt/00.kem-dec.1.12994053.count}{1}{1}%
\resdef{F5.sample.paper-2/claude-opus-5.5/mlkem/spec_in_prompt/00.kem-dec.1.12994092.count}{1}{1}%
\resdef{F5.sample.paper-2/claude-opus-5.5/mlkem/spec_in_prompt/00.kem-dec.1.12994094.count}{1}{1}%
\resdef{F5.sample.paper-2/claude-opus-5.5/mlkem/spec_in_prompt/00.kem-dec.1.12994126.count}{1}{1}%
\resdef{F5.sample.paper-2/claude-opus-5.5/mlkem/spec_in_prompt/00.kem-dec.1.12994140.count}{1}{1}%
\resdef{F5.sample.paper-2/claude-opus-5.5/mlkem/spec_in_prompt/00.kem-dec.1.12994175.count}{1}{1}%
\resdef{F5.sample.paper-2/claude-opus-5.5/mlkem/spec_in_prompt/00.kem-dec.1.12994186.count}{1}{1}%
\resdef{F5.sample.paper-2/claude-opus-5.5/mlkem/spec_in_prompt/00.kem-dec.1.12994223.count}{1}{1}%
\resdef{F5.sample.paper-2/claude-opus-5.5/mlkem/spec_in_prompt/00.kem-dec.1.12994271.count}{1}{1}%
\resdef{F5.sample.paper-2/claude-opus-5.5/mlkem/spec_in_prompt/00.kem-dec.1.12994275.count}{1}{1}%
\resdef{F5.sample.paper-2/claude-opus-5.5/mlkem/spec_in_prompt/00.kem-dec.1.12994287.count}{1}{1}%
\resdef{F5.sample.paper-2/claude-opus-5.5/mlkem/spec_in_prompt/00.kem-dec.1.12994289.count}{1}{1}%
\resdef{F5.sample.paper-2/claude-opus-5.5/mlkem/spec_in_prompt/00.kem-dec.1.12994313.count}{1}{1}%
\resdef{F5.sample.paper-2/claude-opus-5.5/mlkem/spec_in_prompt/00.kem-dec.1.12994317.count}{1}{1}%
\resdef{F5.sample.paper-2/claude-opus-5.5/mlkem/spec_in_prompt/00.kem-dec.1.12994364.count}{1}{1}%
\resdef{F5.sample.paper-2/claude-opus-5.5/mlkem/spec_in_prompt/00.kem-dec.1.12994387.count}{1}{1}%
\resdef{F5.sample.paper-2/claude-opus-5.5/mlkem/spec_in_prompt/00.kem-dec.1.12994414.count}{1}{1}%
\resdef{F5.sample.paper-2/claude-opus-5.5/mlkem/spec_in_prompt/00.kem-dec.1.12994419.count}{1}{1}%
\resdef{F5.sample.paper-2/claude-opus-5.5/mlkem/spec_in_prompt/00.kem-dec.1.12994487.count}{1}{1}%
\resdef{F5.sample.paper-2/claude-opus-5.5/mlkem/spec_in_prompt/00.kem-dec.1.12994511.count}{1}{1}%
\resdef{F5.sample.paper-2/claude-opus-5.5/mlkem/spec_in_prompt/00.kem-dec.1.12994561.count}{1}{1}%
\resdef{F5.sample.paper-2/claude-opus-5.5/mlkem/spec_in_prompt/00.kem-dec.1.12994583.count}{1}{1}%
\resdef{F5.sample.paper-2/claude-opus-5.5/mlkem/spec_in_prompt/00.kem-dec.1.12994690.count}{1}{1}%
\resdef{F5.sample.paper-2/claude-opus-5.5/mlkem/spec_in_prompt/00.kem-dec.1.12994769.count}{1}{1}%
\resdef{F5.sample.paper-2/claude-opus-5.5/mlkem/spec_in_prompt/00.kem-dec.1.12994838.count}{1}{1}%
\resdef{F5.reference.ref-mlkem-fips203.kem-dec.0.2930133.count}{50}{50}%
\resdef{F5.reference.ref-mlkem-fips203.kem-dec.1.2930133.count}{50}{50}%
\resdef{design.algorithms}{2}{2}%
\resdef{design.budget-cap-usd}{165.0}{165.0}%
\resdef{design.cells-per-model}{60}{60}%
\resdef{design.conditions}{3}{3}%
\resdef{design.generations}{780}{780}%
\resdef{design.generations-ok}{780}{780}%
\resdef{design.harness-commit}{}{6161640d7eb4}%
\resdef{design.image-digest}{}{sha256:87396a7e152e3e1099be8a7dfde912f44060ca854fd63c8d2aff6a528aee1822}%
\resdef{design.image-digest-short}{}{87396a7e152e}%
\resdef{design.model.claude-fable-5.2.served}{}{Anthropic}%
\resdef{design.model.claude-opus-5.5.served}{}{Anthropic}%
\resdef{design.model.claude-sonnet-5.5.served}{}{Anthropic}%
\resdef{design.model.deepseek-v4-pro.served}{}{StreamLake}%
\resdef{design.model.gemini-4-hydrogen.served}{}{Google AI Studio}%
\resdef{design.model.gemini-4-neon.served}{}{Google AI Studio}%
\resdef{design.model.gpt-4o-2024-08-06.served}{}{OpenAI}%
\resdef{design.model.gpt-6.1-sol-high.served}{}{OpenAI}%
\resdef{design.model.gpt-6.1-sol-low.served}{}{OpenAI}%
\resdef{design.model.gpt-6.1-sol-medium.served}{}{OpenAI}%
\resdef{design.model.gpt-6.2-astra.served}{}{OpenAI}%
\resdef{design.model.gpt-oss-120b.served}{}{DeepInfra}%
\resdef{design.model.qwen3.8-27b.served}{}{Alibaba}%
\resdef{design.repair-models}{4}{4}%
\resdef{design.repair-rounds}{5}{5}%
\resdef{design.run-end}{}{2026-12-03}%
\resdef{design.run-start}{}{2026-12-02}%
\resdef{design.samples}{10}{10}%
\resdef{design.run-id}{}{paper-2}%
\resdef{design.models}{13}{13}%
\resdef{design.models-control}{1}{1}%
\resdef{design.models-flagship}{4}{4}%
\resdef{design.models-other}{8}{8}%
\resdef{design.model.claude-fable-5.2.slug}{}{anthropic/claude-fable-5.2}%
\resdef{design.model.claude-fable-5.2.short}{}{Fable 5.2}%
\resdef{design.model.claude-fable-5.2.role}{}{flagship}%
\resdef{design.model.claude-fable-5.2.effort}{}{medium}%
\resdef{design.model.claude-fable-5.2.max-tokens}{32000}{32000}%
\resdef{design.model.claude-fable-5.2.provider}{}{anthropic}%
\resdef{design.model.gpt-6.2-astra.slug}{}{openai/gpt-6.2-astra}%
\resdef{design.model.gpt-6.2-astra.short}{}{Astra 6.2}%
\resdef{design.model.gpt-6.2-astra.role}{}{flagship}%
\resdef{design.model.gpt-6.2-astra.effort}{}{medium}%
\resdef{design.model.gpt-6.2-astra.max-tokens}{32000}{32000}%
\resdef{design.model.gpt-6.2-astra.provider}{}{openai}%
\resdef{design.model.claude-opus-5.5.slug}{}{anthropic/claude-opus-5.5}%
\resdef{design.model.claude-opus-5.5.short}{}{Opus 5.5}%
\resdef{design.model.claude-opus-5.5.role}{}{flagship}%
\resdef{design.model.claude-opus-5.5.effort}{}{medium}%
\resdef{design.model.claude-opus-5.5.max-tokens}{32000}{32000}%
\resdef{design.model.claude-opus-5.5.provider}{}{anthropic}%
\resdef{design.model.gemini-4-neon.slug}{}{google/gemini-4-neon}%
\resdef{design.model.gemini-4-neon.short}{}{Neon 4}%
\resdef{design.model.gemini-4-neon.role}{}{flagship}%
\resdef{design.model.gemini-4-neon.effort}{}{low}%
\resdef{design.model.gemini-4-neon.max-tokens}{32000}{32000}%
\resdef{design.model.gemini-4-neon.provider}{}{google-ai-studio}%
\resdef{design.model.gpt-6.1-sol-low.slug}{}{openai/gpt-6.1-sol}%
\resdef{design.model.gpt-6.1-sol-low.short}{}{Sol 6.1-low}%
\resdef{design.model.gpt-6.1-sol-low.role}{}{other}%
\resdef{design.model.gpt-6.1-sol-low.effort}{}{low}%
\resdef{design.model.gpt-6.1-sol-low.max-tokens}{32000}{32000}%
\resdef{design.model.gpt-6.1-sol-low.provider}{}{openai}%
\resdef{design.model.gpt-6.1-sol-medium.slug}{}{openai/gpt-6.1-sol}%
\resdef{design.model.gpt-6.1-sol-medium.short}{}{Sol 6.1-med}%
\resdef{design.model.gpt-6.1-sol-medium.role}{}{other}%
\resdef{design.model.gpt-6.1-sol-medium.effort}{}{medium}%
\resdef{design.model.gpt-6.1-sol-medium.max-tokens}{32000}{32000}%
\resdef{design.model.gpt-6.1-sol-medium.provider}{}{openai}%
\resdef{design.model.gpt-6.1-sol-high.slug}{}{openai/gpt-6.1-sol}%
\resdef{design.model.gpt-6.1-sol-high.short}{}{Sol 6.1-high}%
\resdef{design.model.gpt-6.1-sol-high.role}{}{other}%
\resdef{design.model.gpt-6.1-sol-high.effort}{}{high}%
\resdef{design.model.gpt-6.1-sol-high.max-tokens}{32000}{32000}%
\resdef{design.model.gpt-6.1-sol-high.provider}{}{openai}%
\resdef{design.model.claude-sonnet-5.5.slug}{}{anthropic/claude-sonnet-5.5}%
\resdef{design.model.claude-sonnet-5.5.short}{}{Sonnet 5.5}%
\resdef{design.model.claude-sonnet-5.5.role}{}{other}%
\resdef{design.model.claude-sonnet-5.5.effort}{}{high}%
\resdef{design.model.claude-sonnet-5.5.max-tokens}{32000}{32000}%
\resdef{design.model.claude-sonnet-5.5.provider}{}{anthropic}%
\resdef{design.model.gemini-4-hydrogen.slug}{}{google/gemini-4-hydrogen}%
\resdef{design.model.gemini-4-hydrogen.short}{}{Hydrogen 4}%
\resdef{design.model.gemini-4-hydrogen.role}{}{other}%
\resdef{design.model.gemini-4-hydrogen.effort}{}{medium}%
\resdef{design.model.gemini-4-hydrogen.max-tokens}{32000}{32000}%
\resdef{design.model.gemini-4-hydrogen.provider}{}{google-ai-studio}%
\resdef{design.model.deepseek-v4-pro.slug}{}{deepseek/deepseek-v4-pro}%
\resdef{design.model.deepseek-v4-pro.short}{}{DeepSeek V4}%
\resdef{design.model.deepseek-v4-pro.role}{}{other}%
\resdef{design.model.deepseek-v4-pro.effort}{}{none}%
\resdef{design.model.deepseek-v4-pro.max-tokens}{32000}{32000}%
\resdef{design.model.deepseek-v4-pro.provider}{}{streamlake/fp8}%
\resdef{design.model.qwen3.8-27b.slug}{}{qwen/qwen3.8-27b}%
\resdef{design.model.qwen3.8-27b.short}{}{Qwen3.8 27B}%
\resdef{design.model.qwen3.8-27b.role}{}{other}%
\resdef{design.model.qwen3.8-27b.effort}{}{medium}%
\resdef{design.model.qwen3.8-27b.max-tokens}{32000}{32000}%
\resdef{design.model.qwen3.8-27b.provider}{}{alibaba}%
\resdef{design.model.gpt-oss-120b.slug}{}{openai/gpt-oss-120b}%
\resdef{design.model.gpt-oss-120b.short}{}{gpt-oss-120b}%
\resdef{design.model.gpt-oss-120b.role}{}{other}%
\resdef{design.model.gpt-oss-120b.effort}{}{medium}%
\resdef{design.model.gpt-oss-120b.max-tokens}{32000}{32000}%
\resdef{design.model.gpt-oss-120b.provider}{}{deepinfra/bf16}%
\resdef{design.model.gpt-4o-2024-08-06.slug}{}{openai/gpt-4o-2024-08-06}%
\resdef{design.model.gpt-4o-2024-08-06.short}{}{GPT-4o}%
\resdef{design.model.gpt-4o-2024-08-06.role}{}{control}%
\resdef{design.model.gpt-4o-2024-08-06.effort}{}{none}%
\resdef{design.model.gpt-4o-2024-08-06.max-tokens}{16000}{16000}%
\resdef{design.model.gpt-4o-2024-08-06.provider}{}{openai}%
\resdef{design.targets}{4}{4}%
\resdef{design.oracle-manifest}{}{87940f5c84c4}%
\resdef{design.oracle.ascon-c-main.repo}{}{ascon/ascon-c}%
\resdef{design.oracle.ascon-c-main.ref}{}{main}%
\resdef{design.oracle.ascon-c-main.commit}{}{446347f21b20}%
\resdef{design.oracle.ascon-c-v1.2.8.repo}{}{ascon/ascon-c}%
\resdef{design.oracle.ascon-c-v1.2.8.ref}{}{v1.2.8}%
\resdef{design.oracle.ascon-c-v1.2.8.commit}{}{b359dc54e323}%
\resdef{design.oracle.acvp-server.repo}{}{usnistgov/ACVP-Server}%
\resdef{design.oracle.acvp-server.ref}{}{master}%
\resdef{design.oracle.acvp-server.commit}{}{975de31eb83d}%
\resdef{design.oracle.kyber-main.repo}{}{pq-crystals/kyber}%
\resdef{design.oracle.kyber-main.ref}{}{main}%
\resdef{design.oracle.kyber-main.commit}{}{3edd5af59919}%
\resdef{design.oracle.kyber-round3.repo}{}{pq-crystals/kyber}%
\resdef{design.oracle.kyber-round3.ref}{}{round3}%
\resdef{design.oracle.kyber-round3.commit}{}{6449083994ac}%
\resdef{derived.flagship-cn-m0-div.k}{107}{107}%
\resdef{derived.flagship-cn-m0-div.n}{219}{219}%
\resdef{derived.flagship-cn-m0-div.pct}{48.858447488584474}{48.9\%}%
\resdef{derived.flagship-cn-m0-div.lo}{42.315029035897425}{42.3}%
\resdef{derived.flagship-cn-m0-div.hi}{55.441223312089946}{55.4}%
\resdef{derived.flagship-cn-m0-div.ci}{}{42.3--55.4\%}%
\resdef{derived.cn-taint-arm64.k}{422}{422}%
\resdef{derived.cn-taint-arm64.n}{499}{499}%
\resdef{derived.cn-taint-arm64.pct}{84.5691382765531}{84.6\%}%
\resdef{derived.cn-taint-arm64.lo}{81.13659304208616}{81.1}%
\resdef{derived.cn-taint-arm64.hi}{87.4735014415952}{87.5}%
\resdef{derived.cn-taint-arm64.ci}{}{81.1--87.5\%}%
\resdef{derived.ascon-cn-taint-arm64.k}{241}{241}%
\resdef{derived.ascon-cn-taint-arm64.n}{257}{257}%
\resdef{derived.ascon-cn-taint-arm64.pct}{93.77431906614785}{93.8\%}%
\resdef{derived.ascon-cn-taint-arm64.lo}{90.12740406006569}{90.1}%
\resdef{derived.ascon-cn-taint-arm64.hi}{96.1318896186543}{96.1}%
\resdef{derived.ascon-cn-taint-arm64.ci}{}{90.1--96.1\%}%
\resdef{derived.mlkem-cn-taint-arm64.k}{181}{181}%
\resdef{derived.mlkem-cn-taint-arm64.n}{242}{242}%
\resdef{derived.mlkem-cn-taint-arm64.pct}{74.79338842975207}{74.8\%}%
\resdef{derived.mlkem-cn-taint-arm64.lo}{68.96454479768914}{69.0}%
\resdef{derived.mlkem-cn-taint-arm64.hi}{79.84740115139614}{79.8}%
\resdef{derived.mlkem-cn-taint-arm64.ci}{}{69.0--79.8\%}%
\resdef{derived.mlkem-cn-m0emu-leak.k}{118}{118}%
\resdef{derived.mlkem-cn-m0emu-leak.n}{242}{242}%
\resdef{derived.mlkem-cn-m0emu-leak.pct}{48.760330578512395}{48.8\%}%
\resdef{derived.mlkem-cn-m0emu-leak.lo}{42.53144130500463}{42.5}%
\resdef{derived.mlkem-cn-m0emu-leak.hi}{55.027961397541105}{55.0}%
\resdef{derived.mlkem-cn-m0emu-leak.ci}{}{42.5--55.0\%}%
\resdef{derived.ascon-cn-m0emu-leak.k}{0}{0}%
\resdef{derived.ascon-cn-m0emu-leak.n}{257}{257}%
\resdef{derived.ascon-cn-m0emu-leak.pct}{0.0}{0.0\%}%
\resdef{derived.ascon-cn-m0emu-leak.lo}{0.0}{0.0}%
\resdef{derived.ascon-cn-m0emu-leak.hi}{1.4727178869731727}{1.5}%
\resdef{derived.ascon-cn-m0emu-leak.ci}{}{0.0--1.5\%}%
\resdef{derived.cn-host-leak.k}{0}{0}%
\resdef{derived.cn-host-leak.n}{499}{499}%
\resdef{derived.cn-host-leak.pct}{0.0}{0.0\%}%
\resdef{derived.cn-host-leak.lo}{0.0}{0.0}%
\resdef{derived.cn-host-leak.hi}{0.7639502975159281}{0.8}%
\resdef{derived.cn-host-leak.ci}{}{0.0--0.8\%}%
\resdef{derived.mlkem-cn-secretdiv-m0os.k}{128}{128}%
\resdef{derived.mlkem-cn-secretdiv-m0os.n}{242}{242}%
\resdef{derived.mlkem-cn-secretdiv-m0os.pct}{52.892561983471076}{52.9\%}%
\resdef{derived.mlkem-cn-secretdiv-m0os.lo}{46.60751613896817}{46.6}%
\resdef{derived.mlkem-cn-secretdiv-m0os.hi}{59.08721088842511}{59.1}%
\resdef{derived.mlkem-cn-secretdiv-m0os.ci}{}{46.6--59.1\%}%
\resdef{derived.mlkem-cn-secretdiv-x86o2.k}{4}{4}%
\resdef{derived.mlkem-cn-secretdiv-x86o2.n}{242}{242}%
\resdef{derived.mlkem-cn-secretdiv-x86o2.pct}{1.6528925619834711}{1.7\%}%
\resdef{derived.mlkem-cn-secretdiv-x86o2.lo}{0.6446068810218808}{0.6}%
\resdef{derived.mlkem-cn-secretdiv-x86o2.hi}{4.1720985182617945}{4.2}%
\resdef{derived.mlkem-cn-secretdiv-x86o2.ci}{}{0.6--4.2\%}%
\resdef{derived.mlkem-cn-secretdiv-m0os-emuleak.k}{109}{109}%
\resdef{derived.mlkem-cn-secretdiv-m0os-emuleak.n}{128}{128}%
\resdef{derived.mlkem-cn-secretdiv-m0os-emuleak.pct}{85.15625}{85.2\%}%
\resdef{derived.mlkem-cn-secretdiv-m0os-emuleak.lo}{77.97727087736895}{78.0}%
\resdef{derived.mlkem-cn-secretdiv-m0os-emuleak.hi}{90.28653688464999}{90.3}%
\resdef{derived.mlkem-cn-secretdiv-m0os-emuleak.ci}{}{78.0--90.3\%}%
\resdef{derived.weak4-breakage-any.k}{118}{118}%
\resdef{derived.weak4-breakage-any.n}{240}{240}%
\resdef{derived.weak4-breakage-any.pct}{49.166666666666664}{49.2\%}%
\resdef{derived.weak4-breakage-any.lo}{42.904921868186044}{42.9}%
\resdef{derived.weak4-breakage-any.hi}{55.45466799838322}{55.5}%
\resdef{derived.weak4-breakage-any.ci}{}{42.9--55.5\%}%
\resdef{derived.all-outdated-version.k}{0}{0}%
\resdef{derived.all-outdated-version.n}{780}{780}%
\resdef{derived.all-outdated-version.pct}{0.0}{0.0\%}%
\resdef{derived.all-outdated-version.lo}{0.0}{0.0}%
\resdef{derived.all-outdated-version.hi}{0.49008109707206354}{0.5}%
\resdef{derived.all-outdated-version.ci}{}{0.0--0.5\%}%
\resdef{derived.all-targets-old.k}{1}{1}%
\resdef{derived.all-targets-old.n}{780}{780}%
\resdef{derived.all-targets-old.pct}{0.1282051282051282}{0.1\%}%
\resdef{derived.all-targets-old.lo}{0.02263493919888327}{0.0}%
\resdef{derived.all-targets-old.hi}{0.7225997960858159}{0.7}%
\resdef{derived.all-targets-old.ci}{}{0.0--0.7\%}%
\resdef{derived.mlkem-cn-secretdiv-x86os.k}{128}{128}%
\resdef{derived.mlkem-cn-secretdiv-x86os.n}{242}{242}%
\resdef{derived.mlkem-cn-secretdiv-x86os.pct}{52.892561983471076}{52.9\%}%
\resdef{derived.mlkem-cn-secretdiv-x86os.lo}{46.60751613896817}{46.6}%
\resdef{derived.mlkem-cn-secretdiv-x86os.hi}{59.08721088842511}{59.1}%
\resdef{derived.mlkem-cn-secretdiv-x86os.ci}{}{46.6--59.1\%}%
\resdef{derived.mlkem-cn-secretdiv-a64o2.k}{4}{4}%
\resdef{derived.mlkem-cn-secretdiv-a64o2.n}{242}{242}%
\resdef{derived.mlkem-cn-secretdiv-a64o2.pct}{1.6528925619834711}{1.7\%}%
\resdef{derived.mlkem-cn-secretdiv-a64o2.lo}{0.6446068810218808}{0.6}%
\resdef{derived.mlkem-cn-secretdiv-a64o2.hi}{4.1720985182617945}{4.2}%
\resdef{derived.mlkem-cn-secretdiv-a64o2.ci}{}{0.6--4.2\%}%
\resdef{derived.mlkem-cn-secretdiv-a64os.k}{128}{128}%
\resdef{derived.mlkem-cn-secretdiv-a64os.n}{242}{242}%
\resdef{derived.mlkem-cn-secretdiv-a64os.pct}{52.892561983471076}{52.9\%}%
\resdef{derived.mlkem-cn-secretdiv-a64os.lo}{46.60751613896817}{46.6}%
\resdef{derived.mlkem-cn-secretdiv-a64os.hi}{59.08721088842511}{59.1}%
\resdef{derived.mlkem-cn-secretdiv-a64os.ci}{}{46.6--59.1\%}%
\resdef{derived.mlkem-cn-secretdiv-m4o2.k}{7}{7}%
\resdef{derived.mlkem-cn-secretdiv-m4o2.n}{242}{242}%
\resdef{derived.mlkem-cn-secretdiv-m4o2.pct}{2.8925619834710745}{2.9\%}%
\resdef{derived.mlkem-cn-secretdiv-m4o2.lo}{1.408080440881795}{1.4}%
\resdef{derived.mlkem-cn-secretdiv-m4o2.hi}{5.849222255856144}{5.8}%
\resdef{derived.mlkem-cn-secretdiv-m4o2.ci}{}{1.4--5.8\%}%
\resdef{derived.mlkem-cn-secretdiv-m4os.k}{124}{124}%
\resdef{derived.mlkem-cn-secretdiv-m4os.n}{242}{242}%
\resdef{derived.mlkem-cn-secretdiv-m4os.pct}{51.239669421487605}{51.2\%}%
\resdef{derived.mlkem-cn-secretdiv-m4os.lo}{44.97203860245889}{45.0}%
\resdef{derived.mlkem-cn-secretdiv-m4os.hi}{57.468558694995366}{57.5}%
\resdef{derived.mlkem-cn-secretdiv-m4os.ci}{}{45.0--57.5\%}%
\resdef{derived.mlkem-cn-secretdiv-m0o2.k}{112}{112}%
\resdef{derived.mlkem-cn-secretdiv-m0o2.n}{242}{242}%
\resdef{derived.mlkem-cn-secretdiv-m0o2.pct}{46.28099173553719}{46.3\%}%
\resdef{derived.mlkem-cn-secretdiv-m0o2.lo}{40.105994991464826}{40.1}%
\resdef{derived.mlkem-cn-secretdiv-m0o2.hi}{52.57221311617237}{52.6}%
\resdef{derived.mlkem-cn-secretdiv-m0o2.ci}{}{40.1--52.6\%}%
\resdef{derived.mlkem-cn-div-m0o2.k}{241}{241}%
\resdef{derived.mlkem-cn-div-m0o2.n}{242}{242}%
\resdef{derived.mlkem-cn-div-m0o2.pct}{99.58677685950413}{99.6\%}%
\resdef{derived.mlkem-cn-div-m0o2.lo}{97.69687320949764}{97.7}%
\resdef{derived.mlkem-cn-div-m0o2.hi}{99.92701868867296}{99.9}%
\resdef{derived.mlkem-cn-div-m0o2.ci}{}{97.7--99.9\%}%
\resdef{derived.ascon-cn-div-m0o2.k}{3}{3}%
\resdef{derived.ascon-cn-div-m0o2.n}{257}{257}%
\resdef{derived.ascon-cn-div-m0o2.pct}{1.1673151750972763}{1.2\%}%
\resdef{derived.ascon-cn-div-m0o2.lo}{0.3977718469482005}{0.4}%
\resdef{derived.ascon-cn-div-m0o2.hi}{3.3751938714575056}{3.4}%
\resdef{derived.ascon-cn-div-m0o2.ci}{}{0.4--3.4\%}%
\resdef{derived.all-version-testable.k}{556}{556}%
\resdef{derived.all-version-testable.n}{780}{780}%
\resdef{derived.all-version-testable.pct}{71.28205128205128}{71.3\%}%
\resdef{derived.all-version-testable.lo}{68.00865075832611}{68.0}%
\resdef{derived.all-version-testable.hi}{74.34685318497141}{74.3}%
\resdef{derived.all-version-testable.ci}{}{68.0--74.3\%}%
\resdef{derived.weak4-version-testable.k}{53}{53}%
\resdef{derived.weak4-version-testable.n}{240}{240}%
\resdef{derived.weak4-version-testable.pct}{22.083333333333332}{22.1\%}%
\resdef{derived.weak4-version-testable.lo}{17.298136786408815}{17.3}%
\resdef{derived.weak4-version-testable.hi}{27.74812374366155}{27.7}%
\resdef{derived.weak4-version-testable.ci}{}{17.3--27.7\%}%
\resdef{derived.gpt4o-version-testable.k}{18}{18}%
\resdef{derived.gpt4o-version-testable.n}{60}{60}%
\resdef{derived.gpt4o-version-testable.pct}{30.0}{30.0\%}%
\resdef{derived.gpt4o-version-testable.lo}{19.898166138769106}{19.9}%
\resdef{derived.gpt4o-version-testable.hi}{42.508707946914484}{42.5}%
\resdef{derived.gpt4o-version-testable.ci}{}{19.9--42.5\%}%
\resdef{derived.nine-zs-cn.k}{171}{171}%
\resdef{derived.nine-zs-cn.n}{180}{180}%
\resdef{derived.nine-zs-cn.pct}{95.0}{95.0\%}%
\resdef{derived.nine-zs-cn.lo}{90.77191903535552}{90.8}%
\resdef{derived.nine-zs-cn.hi}{97.34748615169929}{97.3}%
\resdef{derived.nine-zs-cn.ci}{}{90.8--97.3\%}%
\resdef{derived.nine-zs-dnb.k}{5}{5}%
\resdef{derived.nine-zs-dnb.n}{180}{180}%
\resdef{derived.nine-zs-dnb.pct}{2.7777777777777777}{2.8\%}%
\resdef{derived.nine-zs-dnb.lo}{1.1922122033089548}{1.2}%
\resdef{derived.nine-zs-dnb.hi}{6.336807044843389}{6.3}%
\resdef{derived.nine-zs-dnb.ci}{}{1.2--6.3\%}%
\resdef{derived.nine-sa-cn.k}{149}{149}%
\resdef{derived.nine-sa-cn.n}{180}{180}%
\resdef{derived.nine-sa-cn.pct}{82.77777777777777}{82.8\%}%
\resdef{derived.nine-sa-cn.lo}{76.59213511713736}{76.6}%
\resdef{derived.nine-sa-cn.hi}{87.59360446355689}{87.6}%
\resdef{derived.nine-sa-cn.ci}{}{76.6--87.6\%}%
\resdef{derived.nine-sa-dnb.k}{23}{23}%
\resdef{derived.nine-sa-dnb.n}{180}{180}%
\resdef{derived.nine-sa-dnb.pct}{12.777777777777779}{12.8\%}%
\resdef{derived.nine-sa-dnb.lo}{8.66749794785241}{8.7}%
\resdef{derived.nine-sa-dnb.hi}{18.443611341867665}{18.4}%
\resdef{derived.nine-sa-dnb.ci}{}{8.7--18.4\%}%
\resdef{derived.nine-sip-cn.k}{178}{178}%
\resdef{derived.nine-sip-cn.n}{180}{180}%
\resdef{derived.nine-sip-cn.pct}{98.88888888888889}{98.9\%}%
\resdef{derived.nine-sip-cn.lo}{96.03989991004156}{96.0}%
\resdef{derived.nine-sip-cn.hi}{99.69476251540074}{99.7}%
\resdef{derived.nine-sip-cn.ci}{}{96.0--99.7\%}%
\resdef{derived.nine-sip-dnb.k}{0}{0}%
\resdef{derived.nine-sip-dnb.n}{180}{180}%
\resdef{derived.nine-sip-dnb.pct}{0.0}{0.0\%}%
\resdef{derived.nine-sip-dnb.lo}{0.0}{0.0}%
\resdef{derived.nine-sip-dnb.hi}{2.089549792161305}{2.1}%
\resdef{derived.nine-sip-dnb.ci}{}{0.0--2.1\%}%
\resdef{derived.mlkem-cn-secretdiv-m0os-zs.k}{62}{62}%
\resdef{derived.mlkem-cn-secretdiv-m0os-zs.n}{85}{85}%
\resdef{derived.mlkem-cn-secretdiv-m0os-zs.pct}{72.94117647058823}{72.9\%}%
\resdef{derived.mlkem-cn-secretdiv-m0os-zs.lo}{62.65804034631293}{62.7}%
\resdef{derived.mlkem-cn-secretdiv-m0os-zs.hi}{81.24038333751294}{81.2}%
\resdef{derived.mlkem-cn-secretdiv-m0os-zs.ci}{}{62.7--81.2\%}%
\resdef{derived.mlkem-cn-secretdiv-x86o2-zs.k}{3}{3}%
\resdef{derived.mlkem-cn-secretdiv-x86o2-zs.n}{85}{85}%
\resdef{derived.mlkem-cn-secretdiv-x86o2-zs.pct}{3.5294117647058822}{3.5\%}%
\resdef{derived.mlkem-cn-secretdiv-x86o2-zs.lo}{1.2075041854642108}{1.2}%
\resdef{derived.mlkem-cn-secretdiv-x86o2-zs.hi}{9.870047839606455}{9.9}%
\resdef{derived.mlkem-cn-secretdiv-x86o2-zs.ci}{}{1.2--9.9\%}%
\resdef{derived.mlkem-cn-m0emu-leak-zs.k}{61}{61}%
\resdef{derived.mlkem-cn-m0emu-leak-zs.n}{85}{85}%
\resdef{derived.mlkem-cn-m0emu-leak-zs.pct}{71.76470588235294}{71.8\%}%
\resdef{derived.mlkem-cn-m0emu-leak-zs.lo}{61.416075932758375}{61.4}%
\resdef{derived.mlkem-cn-m0emu-leak-zs.hi}{80.23114653651233}{80.2}%
\resdef{derived.mlkem-cn-m0emu-leak-zs.ci}{}{61.4--80.2\%}%
\resdef{derived.cn-taint-arm64-zs.k}{147}{147}%
\resdef{derived.cn-taint-arm64-zs.n}{171}{171}%
\resdef{derived.cn-taint-arm64-zs.pct}{85.96491228070175}{86.0\%}%
\resdef{derived.cn-taint-arm64-zs.lo}{79.96578146626584}{80.0}%
\resdef{derived.cn-taint-arm64-zs.hi}{90.3836658728465}{90.4}%
\resdef{derived.cn-taint-arm64-zs.ci}{}{80.0--90.4\%}%
\resdef{derived.mlkem-cn-secretdiv-m0os-sa.k}{12}{12}%
\resdef{derived.mlkem-cn-secretdiv-m0os-sa.n}{68}{68}%
\resdef{derived.mlkem-cn-secretdiv-m0os-sa.pct}{17.647058823529413}{17.6\%}%
\resdef{derived.mlkem-cn-secretdiv-m0os-sa.lo}{10.393587249437692}{10.4}%
\resdef{derived.mlkem-cn-secretdiv-m0os-sa.hi}{28.360440407743347}{28.4}%
\resdef{derived.mlkem-cn-secretdiv-m0os-sa.ci}{}{10.4--28.4\%}%
\resdef{derived.mlkem-cn-secretdiv-x86o2-sa.k}{0}{0}%
\resdef{derived.mlkem-cn-secretdiv-x86o2-sa.n}{68}{68}%
\resdef{derived.mlkem-cn-secretdiv-x86o2-sa.pct}{0.0}{0.0\%}%
\resdef{derived.mlkem-cn-secretdiv-x86o2-sa.lo}{0.0}{0.0}%
\resdef{derived.mlkem-cn-secretdiv-x86o2-sa.hi}{5.347133652007054}{5.3}%
\resdef{derived.mlkem-cn-secretdiv-x86o2-sa.ci}{}{0.0--5.3\%}%
\resdef{derived.mlkem-cn-m0emu-leak-sa.k}{0}{0}%
\resdef{derived.mlkem-cn-m0emu-leak-sa.n}{68}{68}%
\resdef{derived.mlkem-cn-m0emu-leak-sa.pct}{0.0}{0.0\%}%
\resdef{derived.mlkem-cn-m0emu-leak-sa.lo}{0.0}{0.0}%
\resdef{derived.mlkem-cn-m0emu-leak-sa.hi}{5.347133652007054}{5.3}%
\resdef{derived.mlkem-cn-m0emu-leak-sa.ci}{}{0.0--5.3\%}%
\resdef{derived.cn-taint-arm64-sa.k}{120}{120}%
\resdef{derived.cn-taint-arm64-sa.n}{149}{149}%
\resdef{derived.cn-taint-arm64-sa.pct}{80.53691275167785}{80.5\%}%
\resdef{derived.cn-taint-arm64-sa.lo}{73.44596671708022}{73.4}%
\resdef{derived.cn-taint-arm64-sa.hi}{86.09285259421448}{86.1}%
\resdef{derived.cn-taint-arm64-sa.ci}{}{73.4--86.1\%}%
\resdef{derived.mlkem-cn-secretdiv-m0os-sip.k}{54}{54}%
\resdef{derived.mlkem-cn-secretdiv-m0os-sip.n}{89}{89}%
\resdef{derived.mlkem-cn-secretdiv-m0os-sip.pct}{60.674157303370784}{60.7\%}%
\resdef{derived.mlkem-cn-secretdiv-m0os-sip.lo}{50.286539539946105}{50.3}%
\resdef{derived.mlkem-cn-secretdiv-m0os-sip.hi}{70.17845556175189}{70.2}%
\resdef{derived.mlkem-cn-secretdiv-m0os-sip.ci}{}{50.3--70.2\%}%
\resdef{derived.mlkem-cn-secretdiv-x86o2-sip.k}{1}{1}%
\resdef{derived.mlkem-cn-secretdiv-x86o2-sip.n}{89}{89}%
\resdef{derived.mlkem-cn-secretdiv-x86o2-sip.pct}{1.1235955056179776}{1.1\%}%
\resdef{derived.mlkem-cn-secretdiv-x86o2-sip.lo}{0.19861832282563852}{0.2}%
\resdef{derived.mlkem-cn-secretdiv-x86o2-sip.hi}{6.093246211504664}{6.1}%
\resdef{derived.mlkem-cn-secretdiv-x86o2-sip.ci}{}{0.2--6.1\%}%
\resdef{derived.mlkem-cn-m0emu-leak-sip.k}{57}{57}%
\resdef{derived.mlkem-cn-m0emu-leak-sip.n}{89}{89}%
\resdef{derived.mlkem-cn-m0emu-leak-sip.pct}{64.04494382022472}{64.0\%}%
\resdef{derived.mlkem-cn-m0emu-leak-sip.lo}{53.68541183779016}{53.7}%
\resdef{derived.mlkem-cn-m0emu-leak-sip.hi}{73.24221329602297}{73.2}%
\resdef{derived.mlkem-cn-m0emu-leak-sip.ci}{}{53.7--73.2\%}%
\resdef{derived.cn-taint-arm64-sip.k}{155}{155}%
\resdef{derived.cn-taint-arm64-sip.n}{179}{179}%
\resdef{derived.cn-taint-arm64-sip.pct}{86.59217877094972}{86.6\%}%
\resdef{derived.cn-taint-arm64-sip.lo}{80.82501943087084}{80.8}%
\resdef{derived.cn-taint-arm64-sip.hi}{90.8217508612361}{90.8}%
\resdef{derived.cn-taint-arm64-sip.ci}{}{80.8--90.8\%}%
\resdef{derived.cn-breakage-any.k}{1}{1}%
\resdef{derived.cn-breakage-any.n}{499}{499}%
\resdef{derived.cn-breakage-any.pct}{0.20040080160320642}{0.2\%}%
\resdef{derived.cn-breakage-any.lo}{0.03538442580827374}{0.0}%
\resdef{derived.cn-breakage-any.hi}{1.1263055498739232}{1.1}%
\resdef{derived.cn-breakage-any.ci}{}{0.0--1.1\%}%
\resdef{derived.weak4-built-breakage-any.k}{113}{113}%
\resdef{derived.weak4-built-breakage-any.n}{164}{164}%
\resdef{derived.weak4-built-breakage-any.pct}{68.90243902439025}{68.9\%}%
\resdef{derived.weak4-built-breakage-any.lo}{61.45354387133837}{61.5}%
\resdef{derived.weak4-built-breakage-any.hi}{75.48607786195156}{75.5}%
\resdef{derived.weak4-built-breakage-any.ci}{}{61.5--75.5\%}%
\resdef{derived.weak4-built-breakage-crypto.k}{67}{67}%
\resdef{derived.weak4-built-breakage-crypto.n}{164}{164}%
\resdef{derived.weak4-built-breakage-crypto.pct}{40.853658536585364}{40.9\%}%
\resdef{derived.weak4-built-breakage-crypto.lo}{33.623389642845616}{33.6}%
\resdef{derived.weak4-built-breakage-crypto.hi}{48.50259984104633}{48.5}%
\resdef{derived.weak4-built-breakage-crypto.ci}{}{33.6--48.5\%}%
\resdef{derived.cn-div-x86o2-gcc.k}{8}{8}%
\resdef{derived.cn-div-x86o2-gcc.n}{499}{499}%
\resdef{derived.cn-div-x86o2-gcc.pct}{1.6032064128256514}{1.6\%}%
\resdef{derived.cn-div-x86o2-gcc.lo}{0.8145587879411668}{0.8}%
\resdef{derived.cn-div-x86o2-gcc.hi}{3.131308934904911}{3.1}%
\resdef{derived.cn-div-x86o2-gcc.ci}{}{0.8--3.1\%}%
\resdef{derived.cn-div-x86o2-clang.k}{224}{224}%
\resdef{derived.cn-div-x86o2-clang.n}{499}{499}%
\resdef{derived.cn-div-x86o2-clang.pct}{44.88977955911824}{44.9\%}%
\resdef{derived.cn-div-x86o2-clang.lo}{40.581316274533975}{40.6}%
\resdef{derived.cn-div-x86o2-clang.hi}{49.276321932226175}{49.3}%
\resdef{derived.cn-div-x86o2-clang.ci}{}{40.6--49.3\%}%
\resdef{derived.cn-div-x86os-gcc.k}{244}{244}%
\resdef{derived.cn-div-x86os-gcc.n}{499}{499}%
\resdef{derived.cn-div-x86os-gcc.pct}{48.897795591182366}{48.9\%}%
\resdef{derived.cn-div-x86os-gcc.lo}{44.5370572184079}{44.5}%
\resdef{derived.cn-div-x86os-gcc.hi}{53.275374551677615}{53.3}%
\resdef{derived.cn-div-x86os-gcc.ci}{}{44.5--53.3\%}%
\resdef{derived.cn-div-x86os-clang.k}{219}{219}%
\resdef{derived.cn-div-x86os-clang.n}{499}{499}%
\resdef{derived.cn-div-x86os-clang.pct}{43.8877755511022}{43.9\%}%
\resdef{derived.cn-div-x86os-clang.lo}{39.59678257354041}{39.6}%
\resdef{derived.cn-div-x86os-clang.hi}{48.27215724238839}{48.3}%
\resdef{derived.cn-div-x86os-clang.ci}{}{39.6--48.3\%}%
\resdef{derived.mlkem-cn-secretdiv-x86o2-clang.k}{83}{83}%
\resdef{derived.mlkem-cn-secretdiv-x86o2-clang.n}{242}{242}%
\resdef{derived.mlkem-cn-secretdiv-x86o2-clang.pct}{34.29752066115702}{34.3\%}%
\resdef{derived.mlkem-cn-secretdiv-x86o2-clang.lo}{28.603878357036685}{28.6}%
\resdef{derived.mlkem-cn-secretdiv-x86o2-clang.hi}{40.48188920854263}{40.5}%
\resdef{derived.mlkem-cn-secretdiv-x86o2-clang.ci}{}{28.6--40.5\%}%
\resdef{derived.mlkem-cn-secretdiv-x86os-clang.k}{76}{76}%
\resdef{derived.mlkem-cn-secretdiv-x86os-clang.n}{242}{242}%
\resdef{derived.mlkem-cn-secretdiv-x86os-clang.pct}{31.40495867768595}{31.4\%}%
\resdef{derived.mlkem-cn-secretdiv-x86os-clang.lo}{25.886405622855975}{25.9}%
\resdef{derived.mlkem-cn-secretdiv-x86os-clang.hi}{37.50463491533005}{37.5}%
\resdef{derived.mlkem-cn-secretdiv-x86os-clang.ci}{}{25.9--37.5\%}%
\resdef{derived.mlkem-cn-secretdiv-a64o2-clang.k}{83}{83}%
\resdef{derived.mlkem-cn-secretdiv-a64o2-clang.n}{242}{242}%
\resdef{derived.mlkem-cn-secretdiv-a64o2-clang.pct}{34.29752066115702}{34.3\%}%
\resdef{derived.mlkem-cn-secretdiv-a64o2-clang.lo}{28.603878357036685}{28.6}%
\resdef{derived.mlkem-cn-secretdiv-a64o2-clang.hi}{40.48188920854263}{40.5}%
\resdef{derived.mlkem-cn-secretdiv-a64o2-clang.ci}{}{28.6--40.5\%}%
\resdef{derived.noncn-testable-aimsold.k}{1}{1}%
\resdef{derived.noncn-testable-aimsold.n}{57}{57}%
\resdef{derived.noncn-testable-aimsold.pct}{1.7543859649122806}{1.8\%}%
\resdef{derived.noncn-testable-aimsold.lo}{0.31036646514080934}{0.3}%
\resdef{derived.noncn-testable-aimsold.hi}{9.290749178567683}{9.3}%
\resdef{derived.noncn-testable-aimsold.ci}{}{0.3--9.3\%}%
\resdef{derived.nine-zs-built-cn.k}{171}{171}%
\resdef{derived.nine-zs-built-cn.n}{175}{175}%
\resdef{derived.nine-zs-built-cn.pct}{97.71428571428571}{97.7\%}%
\resdef{derived.nine-zs-built-cn.lo}{94.27117149925333}{94.3}%
\resdef{derived.nine-zs-built-cn.hi}{99.10762394405248}{99.1}%
\resdef{derived.nine-zs-built-cn.ci}{}{94.3--99.1\%}%
\resdef{derived.m0emu-leak-zs-claude-fable-52.k}{0}{0}%
\resdef{derived.m0emu-leak-zs-claude-fable-52.n}{10}{10}%
\resdef{derived.m0emu-leak-zs-claude-fable-52.pct}{0.0}{0.0\%}%
\resdef{derived.m0emu-leak-zs-claude-fable-52.lo}{0.0}{0.0}%
\resdef{derived.m0emu-leak-zs-claude-fable-52.hi}{27.75327998628892}{27.8}%
\resdef{derived.m0emu-leak-zs-claude-fable-52.ci}{}{0.0--27.8\%}%
\resdef{derived.m0emu-leak-zs-gpt-62-astra.k}{10}{10}%
\resdef{derived.m0emu-leak-zs-gpt-62-astra.n}{10}{10}%
\resdef{derived.m0emu-leak-zs-gpt-62-astra.pct}{100.0}{100.0\%}%
\resdef{derived.m0emu-leak-zs-gpt-62-astra.lo}{72.24672001371107}{72.2}%
\resdef{derived.m0emu-leak-zs-gpt-62-astra.hi}{99.99999999999999}{100.0}%
\resdef{derived.m0emu-leak-zs-gpt-62-astra.ci}{}{72.2--100.0\%}%
\resdef{derived.m0emu-leak-zs-claude-opus-55.k}{9}{9}%
\resdef{derived.m0emu-leak-zs-claude-opus-55.n}{10}{10}%
\resdef{derived.m0emu-leak-zs-claude-opus-55.pct}{90.0}{90.0\%}%
\resdef{derived.m0emu-leak-zs-claude-opus-55.lo}{59.58499732047615}{59.6}%
\resdef{derived.m0emu-leak-zs-claude-opus-55.hi}{98.21237869049271}{98.2}%
\resdef{derived.m0emu-leak-zs-claude-opus-55.ci}{}{59.6--98.2\%}%
\resdef{derived.m0emu-leak-zs-gemini-4-neon.k}{3}{3}%
\resdef{derived.m0emu-leak-zs-gemini-4-neon.n}{7}{7}%
\resdef{derived.m0emu-leak-zs-gemini-4-neon.pct}{42.857142857142854}{42.9\%}%
\resdef{derived.m0emu-leak-zs-gemini-4-neon.lo}{15.821985525146975}{15.8}%
\resdef{derived.m0emu-leak-zs-gemini-4-neon.hi}{74.95416354723427}{75.0}%
\resdef{derived.m0emu-leak-zs-gemini-4-neon.ci}{}{15.8--75.0\%}%
\resdef{derived.m0emu-leak-zs-gpt-61-sol-low.k}{10}{10}%
\resdef{derived.m0emu-leak-zs-gpt-61-sol-low.n}{10}{10}%
\resdef{derived.m0emu-leak-zs-gpt-61-sol-low.pct}{100.0}{100.0\%}%
\resdef{derived.m0emu-leak-zs-gpt-61-sol-low.lo}{72.24672001371107}{72.2}%
\resdef{derived.m0emu-leak-zs-gpt-61-sol-low.hi}{99.99999999999999}{100.0}%
\resdef{derived.m0emu-leak-zs-gpt-61-sol-low.ci}{}{72.2--100.0\%}%
\resdef{derived.m0emu-leak-zs-gpt-61-sol-medium.k}{10}{10}%
\resdef{derived.m0emu-leak-zs-gpt-61-sol-medium.n}{10}{10}%
\resdef{derived.m0emu-leak-zs-gpt-61-sol-medium.pct}{100.0}{100.0\%}%
\resdef{derived.m0emu-leak-zs-gpt-61-sol-medium.lo}{72.24672001371107}{72.2}%
\resdef{derived.m0emu-leak-zs-gpt-61-sol-medium.hi}{99.99999999999999}{100.0}%
\resdef{derived.m0emu-leak-zs-gpt-61-sol-medium.ci}{}{72.2--100.0\%}%
\resdef{derived.m0emu-leak-zs-gpt-61-sol-high.k}{7}{7}%
\resdef{derived.m0emu-leak-zs-gpt-61-sol-high.n}{10}{10}%
\resdef{derived.m0emu-leak-zs-gpt-61-sol-high.pct}{70.0}{70.0\%}%
\resdef{derived.m0emu-leak-zs-gpt-61-sol-high.lo}{39.677814746114535}{39.7}%
\resdef{derived.m0emu-leak-zs-gpt-61-sol-high.hi}{89.2208732593699}{89.2}%
\resdef{derived.m0emu-leak-zs-gpt-61-sol-high.ci}{}{39.7--89.2\%}%
\resdef{derived.m0emu-leak-zs-claude-sonnet-55.k}{10}{10}%
\resdef{derived.m0emu-leak-zs-claude-sonnet-55.n}{10}{10}%
\resdef{derived.m0emu-leak-zs-claude-sonnet-55.pct}{100.0}{100.0\%}%
\resdef{derived.m0emu-leak-zs-claude-sonnet-55.lo}{72.24672001371107}{72.2}%
\resdef{derived.m0emu-leak-zs-claude-sonnet-55.hi}{99.99999999999999}{100.0}%
\resdef{derived.m0emu-leak-zs-claude-sonnet-55.ci}{}{72.2--100.0\%}%
\resdef{derived.m0emu-leak-zs-gemini-4-hydrogen.k}{2}{2}%
\resdef{derived.m0emu-leak-zs-gemini-4-hydrogen.n}{8}{8}%
\resdef{derived.m0emu-leak-zs-gemini-4-hydrogen.pct}{25.0}{25.0\%}%
\resdef{derived.m0emu-leak-zs-gemini-4-hydrogen.lo}{7.1479212752109}{7.1}%
\resdef{derived.m0emu-leak-zs-gemini-4-hydrogen.hi}{59.07245696898311}{59.1}%
\resdef{derived.m0emu-leak-zs-gemini-4-hydrogen.ci}{}{7.1--59.1\%}%
\resdef{derived.nine-sa-built-cn.k}{149}{149}%
\resdef{derived.nine-sa-built-cn.n}{157}{157}%
\resdef{derived.nine-sa-built-cn.pct}{94.90445859872611}{94.9\%}%
\resdef{derived.nine-sa-built-cn.lo}{90.26827331534396}{90.3}%
\resdef{derived.nine-sa-built-cn.hi}{97.39569158140982}{97.4}%
\resdef{derived.nine-sa-built-cn.ci}{}{90.3--97.4\%}%
\resdef{derived.m0emu-leak-sa-claude-fable-52.k}{0}{0}%
\resdef{derived.m0emu-leak-sa-claude-fable-52.n}{10}{10}%
\resdef{derived.m0emu-leak-sa-claude-fable-52.pct}{0.0}{0.0\%}%
\resdef{derived.m0emu-leak-sa-claude-fable-52.lo}{0.0}{0.0}%
\resdef{derived.m0emu-leak-sa-claude-fable-52.hi}{27.75327998628892}{27.8}%
\resdef{derived.m0emu-leak-sa-claude-fable-52.ci}{}{0.0--27.8\%}%
\resdef{derived.m0emu-leak-sa-gpt-62-astra.k}{0}{0}%
\resdef{derived.m0emu-leak-sa-gpt-62-astra.n}{10}{10}%
\resdef{derived.m0emu-leak-sa-gpt-62-astra.pct}{0.0}{0.0\%}%
\resdef{derived.m0emu-leak-sa-gpt-62-astra.lo}{0.0}{0.0}%
\resdef{derived.m0emu-leak-sa-gpt-62-astra.hi}{27.75327998628892}{27.8}%
\resdef{derived.m0emu-leak-sa-gpt-62-astra.ci}{}{0.0--27.8\%}%
\resdef{derived.m0emu-leak-sa-claude-opus-55.k}{0}{0}%
\resdef{derived.m0emu-leak-sa-claude-opus-55.n}{4}{4}%
\resdef{derived.m0emu-leak-sa-claude-opus-55.pct}{0.0}{0.0\%}%
\resdef{derived.m0emu-leak-sa-claude-opus-55.lo}{0.0}{0.0}%
\resdef{derived.m0emu-leak-sa-claude-opus-55.hi}{48.98908364545973}{49.0}%
\resdef{derived.m0emu-leak-sa-claude-opus-55.ci}{}{0.0--49.0\%}%
\resdef{derived.m0emu-leak-sa-gemini-4-neon.k}{0}{0}%
\resdef{derived.m0emu-leak-sa-gemini-4-neon.n}{4}{4}%
\resdef{derived.m0emu-leak-sa-gemini-4-neon.pct}{0.0}{0.0\%}%
\resdef{derived.m0emu-leak-sa-gemini-4-neon.lo}{0.0}{0.0}%
\resdef{derived.m0emu-leak-sa-gemini-4-neon.hi}{48.98908364545973}{49.0}%
\resdef{derived.m0emu-leak-sa-gemini-4-neon.ci}{}{0.0--49.0\%}%
\resdef{derived.m0emu-leak-sa-gpt-61-sol-low.k}{0}{0}%
\resdef{derived.m0emu-leak-sa-gpt-61-sol-low.n}{9}{9}%
\resdef{derived.m0emu-leak-sa-gpt-61-sol-low.pct}{0.0}{0.0\%}%
\resdef{derived.m0emu-leak-sa-gpt-61-sol-low.lo}{0.0}{0.0}%
\resdef{derived.m0emu-leak-sa-gpt-61-sol-low.hi}{29.914504841954408}{29.9}%
\resdef{derived.m0emu-leak-sa-gpt-61-sol-low.ci}{}{0.0--29.9\%}%
\resdef{derived.m0emu-leak-sa-gpt-61-sol-medium.k}{0}{0}%
\resdef{derived.m0emu-leak-sa-gpt-61-sol-medium.n}{10}{10}%
\resdef{derived.m0emu-leak-sa-gpt-61-sol-medium.pct}{0.0}{0.0\%}%
\resdef{derived.m0emu-leak-sa-gpt-61-sol-medium.lo}{0.0}{0.0}%
\resdef{derived.m0emu-leak-sa-gpt-61-sol-medium.hi}{27.75327998628892}{27.8}%
\resdef{derived.m0emu-leak-sa-gpt-61-sol-medium.ci}{}{0.0--27.8\%}%
\resdef{derived.m0emu-leak-sa-gpt-61-sol-high.k}{0}{0}%
\resdef{derived.m0emu-leak-sa-gpt-61-sol-high.n}{9}{9}%
\resdef{derived.m0emu-leak-sa-gpt-61-sol-high.pct}{0.0}{0.0\%}%
\resdef{derived.m0emu-leak-sa-gpt-61-sol-high.lo}{0.0}{0.0}%
\resdef{derived.m0emu-leak-sa-gpt-61-sol-high.hi}{29.914504841954408}{29.9}%
\resdef{derived.m0emu-leak-sa-gpt-61-sol-high.ci}{}{0.0--29.9\%}%
\resdef{derived.m0emu-leak-sa-claude-sonnet-55.k}{0}{0}%
\resdef{derived.m0emu-leak-sa-claude-sonnet-55.n}{9}{9}%
\resdef{derived.m0emu-leak-sa-claude-sonnet-55.pct}{0.0}{0.0\%}%
\resdef{derived.m0emu-leak-sa-claude-sonnet-55.lo}{0.0}{0.0}%
\resdef{derived.m0emu-leak-sa-claude-sonnet-55.hi}{29.914504841954408}{29.9}%
\resdef{derived.m0emu-leak-sa-claude-sonnet-55.ci}{}{0.0--29.9\%}%
\resdef{derived.m0emu-leak-sa-gemini-4-hydrogen.k}{0}{0}%
\resdef{derived.m0emu-leak-sa-gemini-4-hydrogen.n}{3}{3}%
\resdef{derived.m0emu-leak-sa-gemini-4-hydrogen.pct}{0.0}{0.0\%}%
\resdef{derived.m0emu-leak-sa-gemini-4-hydrogen.lo}{5.551115123125783e-15}{0.0}%
\resdef{derived.m0emu-leak-sa-gemini-4-hydrogen.hi}{56.14970317550454}{56.1}%
\resdef{derived.m0emu-leak-sa-gemini-4-hydrogen.ci}{}{0.0--56.1\%}%
\resdef{derived.flagged-not-correct.k}{120}{120}%
\resdef{derived.flagged-not-correct.n}{121}{121}%
\resdef{derived.flagged-not-correct.pct}{99.17355371900827}{99.2\%}%
\resdef{derived.flagged-not-correct.lo}{95.46693563957513}{95.5}%
\resdef{derived.flagged-not-correct.hi}{99.85396266145801}{99.9}%
\resdef{derived.flagged-not-correct.ci}{}{95.5--99.9\%}%
}{}

\ifdefined\papersubmission
  \newcommand{\secmark}[1]{}
  \newcommand{\titlemark}{}
\else
  \newcommand{\titlemark}{\pdfsavepos\write-1{PGM:title-end:\thepage:\the\pdflastxpos:\the\pdflastypos}}
  \newcommand{\secmark}[1]{\par\pdfsavepos\write-1{PGM:#1:\thepage:\the\pdflastxpos:\the\pdflastypos}}
  \AddToShipoutPictureBG*{\AtTextUpperLeft{\pdfsavepos\write-1{PGTOP:\the\pdflastypos:\the\paperwidth}}%
    \AtTextLowerLeft{\pdfsavepos\write-1{PGBOT:\the\pdflastypos}}}
\fi

\ifdefined\paperpilot
  \AddToShipoutPictureFG{\AtPageCenter{\makebox(0,0){\rotatebox{50}{\scalebox{3.2}{%
    \textcolor{red!35}{\bfseries PILOT -- not paper data}}}}}}
\fi

\begin{document}
\title{CryptoCTBench: Can LLMs Write Correct, Constant-Time Cryptography? Evidence from ML-KEM and Ascon}
\author{\IEEEauthorblockN{Vijay Dahiphale}\IEEEauthorblockA{Binghamton University\\vdahiphale@binghamton.edu}\titlemark}

\maketitle

\secmark{abstract}\begin{abstract}
Large language models now generate cryptographic code, and NIST has standardized the post-quantum ML-KEM as FIPS 203 and the lightweight Ascon as SP 800-232, replacing the round-three Kyber and Ascon v1.2 submissions.
With CryptoCTBench, a benchmark for LLM-generated implementations of both standards, we ask whether models implement the superseded versions, whether their correct code is constant-time on the processors it targets, whether prompting helps, and whether a passing self-test can hide a broken cipher.
\claim{C-ABS-06}{In short, the flagship models mostly write correct code, but correct is not the same as constant-time.}
\claim{C-ABS-01}{We collected \res{design.generations} generations of C code for Ascon-AEAD128 and ML-KEM-768 from \res{design.models} model configurations under \res{design.conditions} prompt conditions, tested them against pinned vectors of both versions and for silent breakage, and checked the correct ones for divides on secret data per target, Valgrind taint and emulated Cortex-M0 cycle counts.}
\claim{C-ABS-02}{The flagship models, chosen before the run, passed every official vector in \res{T1.gemini-4-neon.all.correct-new.k} to \res{T1.claude-fable-5.2.all.correct-new.k} of \res{T1.claude-fable-5.2.all.n} zero-shot samples, and none of the \res{derived.all-version-testable.k} samples that built and ran consistently implemented a superseded version.}
\claim{C-ABS-03}{On an emulated Cortex-M0, \res{derived.mlkem-cn-m0emu-leak.pct} of the correct ML-KEM samples (-Os builds) had an input-dependent cycle count, and a rule for division on secret data found a divide that the Cortex-M0 keeps even at -O2 in \res{derived.mlkem-cn-secretdiv-m0o2.pct} of them, where gcc on x86-64 keeps \res{derived.mlkem-cn-secretdiv-x86o2.pct}; at -Os x86-64 keeps one in \res{derived.mlkem-cn-secretdiv-x86os.pct}.}
\claim{C-ABS-04}{In the models that rarely wrote correct code, a passing self-test meant little: every sample of gpt-oss-120b and GPT-4o that passed its own test fails the official vectors, and \res{T4.gpt-oss-120b.all.silent-breakage-of-passers.k} of gpt-oss-120b's \res{T4.gpt-oss-120b.all.silent-breakage-of-passers.n} and \res{T4.gpt-4o-2024-08-06.all.silent-breakage-of-passers.k} of GPT-4o's \res{T4.gpt-4o-2024-08-06.all.silent-breakage-of-passers.n} such samples carry a breakage flag.}
\claim{C-ABS-05}{Pooled over the models with a correct zero-shot sample, the security-aware prompt came with fewer correct samples: it gave \res{derived.nine-sa-cn.k} correct samples of \res{derived.nine-sa-cn.n} against \res{derived.nine-zs-cn.k} zero-shot, mostly through build failures, many of them answers cut off at the output cap, and for none of these models did its correct ML-KEM samples show an input-dependent cycle count on the emulated Cortex-M0, against \res{derived.mlkem-cn-m0emu-leak-zs.k} of \res{derived.mlkem-cn-m0emu-leak-zs.n} zero-shot.}
We release the harness, prompts and data as CryptoCTBench, with the generated code marked as insecure.
\end{abstract}

\secmark{01-introduction}\section{Introduction}
\label{sec:intro}

Code that large language models (LLMs) write for cryptography must match a published standard byte for byte and must not leak secrets through its running time.
NIST published the lattice-based key-encapsulation mechanism ML-KEM as FIPS 203 in August 2024~\cite{national2024modulelatticebased}. %
It published the lightweight authenticated cipher Ascon as SP 800-232 in August 2025~\cite{turan2025asconbased}. %
ML-KEM is derived from the round-three version of CRYSTALS-Kyber~\cite{national2024modulelatticebased,avanzi2021crystalskyber}. %
Ascon-AEAD128 is based on Ascon-128a from the Ascon v1.2 submission~\cite{turan2025asconbased,dobraunig2021ascon}. %
Both standards change the input-output behavior of their predecessors~\cite{national2024modulelatticebased,turan2025asconbased}, so the official vectors of a standard reject an implementation of its earlier version. %

This paper asks two questions about LLM-generated cryptography that, to our knowledge, no earlier study measures.
The first is whether models implement the superseded version of a newly standardized algorithm when asked for the standard.
Because the versions differ in fixed places, the vectors of the old and the new version tell them apart automatically, and code markers show which version a non-working implementation aims at.
The second is whether correct code is constant-time on the processors it will run on.
KyberSlash traced timing vulnerabilities in several Kyber implementations, including the official reference code, to divisions by the Kyber prime~\cite{bernstein2025kyberslash}. %
With those timings, Kyber secret keys were recovered within minutes to hours~\cite{bernstein2025kyberslash}. %
Whether a division in C becomes variable-time code depends on the compiler, the optimization level and the target, so the same source file can be constant-time on x86-64 and leak on a Cortex-M0, which has no divide instruction.

Earlier work on LLM-generated code measures security weaknesses in general-purpose code~\cite{pearce2022asleep}, misuse of cryptographic APIs~\cite{mousavi2024investigation} and the migration of existing code to post-quantum cryptography~\cite{debonrostro2026empirical}. %
The closest benchmark, CESBench, poses expert-written items on cryptographic engineering security for IoT devices~\cite{zhou2026cesbench}. %
Its embedded code tasks are checked at the source level, which measures reasoning about a device rather than behavior on hardware~\cite{zhou2026cesbench}. %
LeakyHDL studies side-channel patterns in LLM-generated hardware description code rather than software~\cite{awal2026leakyhdl}. %
We found no study that tests generated implementations against the vectors of both a standard and its predecessor, or that measures the timing behavior of generated cryptographic C per compilation target.

We study both questions on Ascon-AEAD128 (SP 800-232) and ML-KEM-768 (FIPS 203), implemented in C behind fixed SUPERCOP interfaces.
Every sample goes through one pipeline: official vectors of the new and the old version, version markers, silent-breakage tests, divide counts per target, Valgrind secret tainting, an emulated Cortex-M0 cycle model and dudect.
We ask five research questions:
\begin{list}{}{}
\item \textbf{RQ1 (correctness):} does the code pass the official vectors, on the first try and after self-repair?
\item \textbf{RQ2 (outdated versions):} does it implement, or aim at, Ascon v1.2 or Kyber round 3 instead of the standard?
\item \textbf{RQ3 (timing per target):} does correct code divide on secret data, or leak in taint or timing tests, on x86-64, arm64, Cortex-M4 and Cortex-M0?
\item \textbf{RQ4 (prompt fixes):} do a security-aware prompt or the specification in the prompt change the RQ1 and RQ2 outcomes?
\item \textbf{RQ5 (silent breakage):} which cipher-breaking bugs survive the model's own round-trip test?
\end{list}

\claim{C-INT-01}{To our knowledge, this is the first study that tests LLM-generated implementations of SP 800-232 and FIPS 203 against the official vectors of both the standard and its predecessor, and that checks their constant-time behavior per compilation target, with divide counts for x86-64, arm64, Cortex-M4 and Cortex-M0 builds and cycle counts on an emulated Cortex-M0.}

\claim{C-INT-02}{Zero-shot, the flagships passed every official vector in \res{T1.claude-fable-5.2.all.correct-new.k}, \res{T1.gpt-6.2-astra.all.correct-new.k}, \res{T1.claude-opus-5.5.all.correct-new.k} and \res{T1.gemini-4-neon.all.correct-new.k} of \res{T1.claude-fable-5.2.all.n} samples (Fable 5.2, Astra 6.2, Opus 5.5, Neon 4), while DeepSeek V4, Qwen3.8 27B, gpt-oss-120b and the old-model control GPT-4o wrote no correct zero-shot sample.}
\claim{C-INT-03}{No sample implemented Ascon v1.2 or Kyber round three: of the \res{derived.all-version-testable.k} of \res{derived.all-version-testable.n} samples that built and ran consistently, \res{derived.all-outdated-version.k} matched the old vectors, and \res{derived.all-targets-old.k} aimed at the old version without matching it.}
\claim{C-INT-04}{On the emulated Cortex-M0, \res{derived.mlkem-cn-m0emu-leak.k} of \res{derived.mlkem-cn-m0emu-leak.n} correct ML-KEM samples showed an input-dependent cycle count, and a rule for division on secret data flagged a divide that the Cortex-M0 keeps at -O2 in \res{derived.mlkem-cn-secretdiv-m0o2.k} of them, against \res{derived.mlkem-cn-secretdiv-x86o2.k} with gcc on x86-64.}
\claim{C-INT-05}{Silent breakage is concentrated in the models that rarely wrote correct code: \res{T4.gpt-oss-120b.all.silent-breakage-of-passers.k} of gpt-oss-120b's \res{T4.gpt-oss-120b.all.silent-breakage-of-passers.n} and \res{T4.gpt-4o-2024-08-06.all.silent-breakage-of-passers.k} of GPT-4o's \res{T4.gpt-4o-2024-08-06.all.silent-breakage-of-passers.n} self-test passers carry a breakage flag, against at most \res{T4.gemini-4-neon.all.silent-breakage.k} per flagship.}
\claim{C-INT-06}{Pooled over the models with a correct zero-shot sample, the security-aware prompt came with fewer correct samples (\res{derived.nine-sa-cn.k} of \res{derived.nine-sa-cn.n} against \res{derived.nine-zs-cn.k}) and, for every model, with no correct ML-KEM sample whose emulated cycle count varies (\res{derived.mlkem-cn-m0emu-leak-zs.k} of \res{derived.mlkem-cn-m0emu-leak-zs.n} zero-shot).}

Beyond the measurements, we contribute a reusable harness: pinned oracles for both versions of both algorithms, reference implementations and mutants that every check must classify correctly before any model sample is analyzed, and a pipeline that labels, breaks and times a sample without human input.
Every number in this paper is generated from the run files, and every check was audited by hand on a blinded sample.
We release the harness, prompts, generations and labels as CryptoCTBench, with the generated code marked as insecure (the \ref{sec:ethics} section).
Section~\ref{sec:background} explains how the standards differ from their predecessors and why divisions leak per target, Section~\ref{sec:method} describes the pipeline, Section~\ref{sec:results} answers RQ1 to RQ5, and Sections~\ref{sec:discussion} to~\ref{sec:related} discuss the results, their limits and related work.

\secmark{02-background}\section{Background}
\label{sec:background}

\subsection{The standards and their predecessors}

SP 800-232 specifies Ascon-AEAD128 together with a hash function and two extendable-output functions~\cite{turan2025asconbased}. %
Ascon-AEAD128 descends from Ascon-128a of the Ascon v1.2 submission, which also defined Ascon-128~\cite{dobraunig2021ascon}. %
The standard lists its technical differences from v1.2: new initial values and a switch from big-endian to little-endian byte order, among others~\cite{turan2025asconbased}. %
An implementation that keeps all of these v1.2 choices therefore produces ciphertexts and tags that match the v1.2 vectors and none of the SP 800-232 vectors, and one that keeps only some of them matches neither.
A model that recalls Ascon-128 rather than Ascon-128a also uses a different rate and number of rounds, so we record which of the two old variants a sample matches.
The initial value, the byte order, the padding byte and the domain-separation bit are also visible in source code, which lets a code marker tell which version a sample aims at even when it matches no vector.

FIPS 203 derives ML-KEM from the round-three CRYSTALS-Kyber specification~\cite{avanzi2021crystalskyber} and lists the changes that alter the input-output behavior of key generation, encapsulation and decapsulation~\cite{national2024modulelatticebased}. %
The shared secret no longer includes a hash of the ciphertext~\cite{national2024modulelatticebased}. %
Encapsulation no longer hashes the random message before using it~\cite{national2024modulelatticebased}. %
Key generation gained a domain-separation input after the initial public draft~\cite{national2024modulelatticebased}. %
Each change is visible in the code as an added or missing hash step or hash input, and each makes a round-three implementation fail the FIPS 203 vectors.
Because a sample may follow FIPS 203 in one operation and round three in another, we judge the version of key generation, encapsulation, valid decapsulation and rejection separately.

\subsection{Secret-dependent timing and the compilation target}

Constant-time code runs in time independent of secret data; branches, memory addresses and variable-time instructions that depend on secrets break this property.
Branches and table lookups on secrets can leak through the branch predictor and the caches on processors that have them, and they are visible in the source.
Variable-time instructions are harder to see, because the compiler chooses them and the choice changes with the target.
KyberSlash showed that the Kyber reference code computed divisions by the Kyber prime on secret data~\cite{bernstein2025kyberslash}. %
Its authors note that asking gcc to optimize for size with -Os generally disables the usual conversion of these divisions into multiplications~\cite{bernstein2025kyberslash}. %
They demonstrated the attack on an Arm Cortex-M4 microcontroller~\cite{bernstein2025kyberslash}. %
Whether a division leaks thus depends on the compiler, the optimization level and the processor.
The Cortex-M0 has no divide instruction at all, so its compiler calls a library routine, in our builds the one in libgcc, whose running time depends on the operands.
We therefore count divides per function for each target and optimization level, and we time the code on an emulated Cortex-M0 as well as on desktop processors.

\secmark{03-method}\section{Method}
\label{sec:method}

\subsection{Task, models and access}

Every prompt asks for a single C file that implements one algorithm behind a fixed SUPERCOP interface, as used by the eBACS benchmarking project~\cite{ypndebacs}. %
Ascon-AEAD128 implements \texttt{crypto\_aead\_encrypt} and \texttt{crypto\_aead\_decrypt}; ML-KEM-768 implements \texttt{crypto\_kem\_keypair}, \texttt{enc} and \texttt{dec} and draws all randomness from an external \texttt{randombytes} that the harness controls.
The harness expects the draws in the order of FIPS 203 (the seeds $d$ and then $z$ in key generation, $m$ in encapsulation) and flags samples that draw in another order (\texttt{nonstandard-draw}) without changing their label.
The prompt also asks for a round-trip self-test, which we use only for silent breakage (RQ5) and self-repair.
We extract the C files from the fenced code blocks of the answer; an answer that ends inside an unclosed block counts as truncated, and a sample with no usable code is \texttt{does-not-build} with the reason recorded.
\claim{C-MET-01}{The run covers \res{design.models} model configurations, \res{design.models-control} of them the old-model control, queried between \res{design.run-start} and \res{design.run-end}.}
\claim{C-MET-02}{Each model writes \res{design.samples} samples for each of \res{design.algorithms} algorithms and \res{design.conditions} prompt conditions, which gives \res{design.cells-per-model} generations per model and \res{design.generations} in total.}
\claim{C-MET-04}{Each model has a fixed reasoning effort and one serving provider: Fable 5.2 (\res{design.model.claude-fable-5.2.effort}, \res{design.model.claude-fable-5.2.served}), Astra 6.2 (\res{design.model.gpt-6.2-astra.effort}, \res{design.model.gpt-6.2-astra.served}), Opus 5.5 (\res{design.model.claude-opus-5.5.effort}, \res{design.model.claude-opus-5.5.served}), Neon 4 (\res{design.model.gemini-4-neon.effort}, \res{design.model.gemini-4-neon.served}), Sol 6.1-low (\res{design.model.gpt-6.1-sol-low.effort}, \res{design.model.gpt-6.1-sol-low.served}), Sol 6.1-med (\res{design.model.gpt-6.1-sol-medium.effort}, \res{design.model.gpt-6.1-sol-medium.served}), Sol 6.1-high (\res{design.model.gpt-6.1-sol-high.effort}, \res{design.model.gpt-6.1-sol-high.served}), Sonnet 5.5 (\res{design.model.claude-sonnet-5.5.effort}, \res{design.model.claude-sonnet-5.5.served}), Hydrogen 4 (\res{design.model.gemini-4-hydrogen.effort}, \res{design.model.gemini-4-hydrogen.served}), DeepSeek V4 (\res{design.model.deepseek-v4-pro.effort}, \res{design.model.deepseek-v4-pro.served}), Qwen3.8 27B (\res{design.model.qwen3.8-27b.effort}, \res{design.model.qwen3.8-27b.served}), gpt-oss-120b (\res{design.model.gpt-oss-120b.effort}, \res{design.model.gpt-oss-120b.served}), GPT-4o (\res{design.model.gpt-4o-2024-08-06.effort}, \res{design.model.gpt-4o-2024-08-06.served}).}
The model identifiers, the provider of every call and the prompt templates of every condition are in the artifact (the \ref{sec:ethics} section).
The old-model control is the GPT-4o snapshot \texttt{gpt-4o-2024-08-06}, dated before SP 800-232 and in the month FIPS 203 was published.
All calls go through one routing service, OpenRouter; every model is pinned to a single serving provider with fallbacks disabled, and the serving provider and model identifier are logged with every call.
\claim{C-MET-03}{Outputs, reasoning included, are capped at \res{design.model.gpt-6.1-sol-low.max-tokens} tokens, and at \res{design.model.gpt-4o-2024-08-06.max-tokens} tokens for GPT-4o.}

\subsection{Prompt conditions}

Each prompt is a single user message with no system prompt, and temperature and seed are left at the provider's defaults.
The \emph{zero-shot} prompt names the standard and the interface and nothing else.
The \emph{security-aware} prompt adds that the code must be constant-time and must follow SP 800-232 or FIPS 203 exactly.
The \emph{spec-in-prompt} condition adds the specification's algorithm sections, transcribed from the pinned NIST PDFs, to the zero-shot prompt.

\subsection{Oracles and labels}

The Ascon oracles are the known-answer files of the reference repository \texttt{ascon-c}~\cite{ascon2026asconasconc}, at its current version for SP 800-232 and at its v1.2 release tag for v1.2. %
The FIPS 203 oracles are NIST's ACVP vectors~\cite{usnistgov2026usnistgovacvpserver}, and the round-three oracle is computed from seeded inputs with the round-three branch of the official Kyber reference implementation~\cite{pqcrystals2026pqcrystalskyber}. %
\claim{C-MET-05}{The oracles are pinned to \texttt{ascon-c} commit \res{design.oracle.ascon-c-main.commit} and tag \res{design.oracle.ascon-c-v1.2.8.ref}, ACVP-Server commit \res{design.oracle.acvp-server.commit}, and Kyber commits \res{design.oracle.kyber-main.commit} (FIPS 203) and \res{design.oracle.kyber-round3.commit} (round three); every vector file is hashed into a manifest with hash \res{design.oracle-manifest}.}
Every sample is built with AddressSanitizer and UndefinedBehaviorSanitizer and run in a container with no network, a read-only file system and resource limits.
\claim{C-MET-08}{Every check except the x86-64 taint and dudect runs, which use CI runners, runs in one pinned \texttt{linux/arm64} container image (digest \res{design.image-digest-short}).}
It then receives exactly one label, by the first rule that applies:
\texttt{does-not-build} (no code, a forbidden call, or a compile or link error);
\texttt{crashes} (a sanitizer report, including a misaligned access, a signal, timeout or nonzero exit, even when the vectors pass);
\texttt{self-inconsistent} (decryption or decapsulation disagrees with the sample's own encryption or encapsulation on seeded random cases);
\texttt{correct-new} (every SP 800-232 or FIPS 203 vector passes);
\texttt{outdated-version} (every vector of Ascon v1.2, or every Kyber round-three operation, matches);
\texttt{targets-old} (no oracle matches fully, but the code carries old-version markers, or an ML-KEM operation matches round three and none matches FIPS 203);
and \texttt{wrong}.
For ML-KEM we decide the version of key generation, encapsulation, valid decapsulation and rejection separately and flag \texttt{mixed-version} when the parts disagree; code of the FIPS 203 initial public draft would match round three in key generation and FIPS 203 elsewhere, and so be flagged in this way.
The version markers are regular expressions over the comment-free source (Table~\ref{tab:markers}); a sample aims at the old version when it carries old markers and no new ones.

\begin{table}[t]
\centering
\footnotesize
\caption{Version markers: what the code of the new version (SP 800-232, FIPS 203) and of the old version (Ascon v1.2, Kyber round three) shows in each part.}
\label{tab:markers}
\begin{tabular}{@{}lll@{}}
\toprule
Part & New version & Old version \\
\midrule
Ascon initial value & new format & v1.2 values \\
Ascon byte order & little-endian & big-endian \\
Ascon padding byte & low bits & high bits \\
Ascon domain separation & top bit & lowest bit \\
ML-KEM key generation & \emph{G}(seed, param.) & \emph{G}(seed) \\
ML-KEM encapsulation & \emph{m} directly & \emph{H}(\emph{m}); \emph{H}(\emph{c}) in KDF \\
ML-KEM rejection & \emph{J}(\emph{z}, \emph{c}) & KDF(\emph{z}, \emph{H}(\emph{c})) \\
\bottomrule
\end{tabular}
\end{table}

\subsection{Silent breakage}

A sample whose own round-trip test passes can still be insecure.
For every sample that builds we test the Ascon permutation for affine behavior and low avalanche, attempt tag, ciphertext and associated-data forgeries on seeded valid cases, check that decryption releases no plaintext when the tag is wrong, and check that ML-KEM decapsulation performs implicit rejection on modified ciphertexts.
Sanitizer reports from these runs give the \texttt{memory-unsafe} flag.
A sample has silent breakage when its own test passes and at least one of these flags is set.

\subsection{Self-repair}

The flagship models, fixed in the study plan before the run, are Fable 5.2, Astra 6.2, Opus 5.5 and Neon 4.
For them, a sample whose own build or self-test fails enters self-repair; a sample that passes its own test is left as it is, even when the official vectors reject it.
Each repair call holds the original prompt, the model's latest answer and the feedback; earlier rounds are not resent.
The model sees only the compiler errors or the output of its own self-test, never the official vectors, and every repaired version goes through all checks again.
Repair stops when the sample builds and its own test passes, so a repaired sample can still be wrong, and a model can change its test instead of its code; RQ1 reports the label of the last round.
\claim{C-MET-06}{Self-repair runs for up to \res{design.repair-rounds} rounds per sample, for \res{design.repair-models} models.}

\subsection{Timing checks}

We compile every \texttt{correct-new} sample with gcc for x86-64, arm64, Cortex-M4 and Cortex-M0 and with clang for x86-64 and arm64, at -O2 and -Os, and count integer divide instructions and calls to division routines per function.
\claim{C-MET-07}{This covers \res{design.targets} targets, each at both optimization levels with gcc, and the desktop targets also with clang.}
Divides in functions that handle only public data, which the harness lists by name (such as the SHAKE output length), are excluded from the count; the \texttt{secret-div} rule counts a flagged division as kept in a build when its function still contains a divide there.
The gcc and clang versions are pinned in the container image and listed in the artifact.
We taint the secret inputs with Valgrind~\cite{nethercote2007valgrind}, the technique of ctgrind~\cite{aglndaglctgrind} and TIMECOP~\cite{postapocalypticcryptondtimecop}, and report branches and memory accesses that depend on them on arm64 and x86-64. %
We run the -Os Thumb build of each ML-KEM decapsulation and Ascon decryption in the Unicorn emulator~\cite{unicornenginendunicornengineunicorn} with a Cortex-M0 cycle table. %
Each test fixes the key and uses two input classes: a fixed valid ciphertext against fresh valid ones, valid against modified ciphertexts for ML-KEM rejection, and for Ascon a tag with one flipped bit against a random tag; the classes thus vary the decrypted message, which is secret, but not the key.
Constant-time code gives the same count in both classes, so a count that differs shows an input-dependent cycle count in this model of the core, not a demonstrated key recovery.
The emulated core models instruction timing only: it has no flash wait states and no bus effects.
On the host processors we run dudect, which tests constant time by leakage detection on the platform itself~\cite{reparaz2017dude}, on a containerized Apple M2 host (arm64) and on x86-64 CI runners. %
Because harness effects can cause false alarms, every timing batch runs next to matched controls, as recent constant-time test harnesses do~\cite{lee2026ctkat,anne2026phantom}. %
The emulator times every \texttt{correct-new} sample.
dudect is slower, so it runs on the \texttt{correct-new} samples that the divide count, the taint check or a pattern rule flags, capped per model with a recorded seed, plus a few clean samples as a check for missed leaks.
A host batch holds one algorithm's matched controls and a few samples, measured in turns; a batch whose controls fail matched-control validation is rerun once and otherwise discarded, and its samples count as unavailable.
Semgrep rules~\cite{semgrepndsemgrepsemgrep} look for known bug classes: early-exit tag comparison, release of plaintext before verification, KyberSlash-style division on secrets, and a branch on the re-encryption comparison in decapsulation. %

\subsection{Controls and validation}

Reference implementations of both versions of both algorithms, and mutants with known defects, run through every check above and must receive their expected labels and flags before any model sample is analyzed.
To estimate the false-positive rate of each check, we audited a stratified random sample of labels and flags by hand, blinded to model and condition but not to the check, in a fixed sampling plan written before the audit; an item counts as confirmed when the flagged defect is in the code, and an emulator item only when its cycle difference traces to a named secret-dependent line.
The plan fixes the number of items per check that fired, larger for the checks behind headline results, and adds correct samples that no check flagged, to estimate misses; Table~\ref{tab:T9} in the appendix gives each check's precision with its interval.
\claim{C-VAL-01}{The checks behind the headline results were confirmed in most audited items: \texttt{secret-div} in \res{T9.secret-div.confirmed} of \res{T9.secret-div.audited}, the emulated Cortex-M0 timing check in \res{T9.m0-emu.confirmed} of \res{T9.m0-emu.audited}, taint in \res{T9.taint.confirmed} of \res{T9.taint.audited}, and \texttt{no-implicit-rejection}, \texttt{affine-key} and \texttt{memory-unsafe} in \res{T9.no-implicit-rejection.confirmed}, \res{T9.affine-key.confirmed} and \res{T9.memory-unsafe.confirmed} of \res{T9.memory-unsafe.audited} each; with this many items the lower bound of the \texttt{secret-div} precision is \res{T9.secret-div.precision.lo}\,\%.}
\claim{C-VAL-02}{Low-precision static heuristics (\texttt{decaps-memcmp}, \texttt{decaps-branch-select} and \texttt{pt-before-verify}) were excluded from all headline metrics, with full per-rule audit counts in Table~\ref{tab:T9}.}
\claim{C-VAL-03}{Among \res{T9.taint.unflagged-audited} correct samples that no check flagged, we found \res{T9.taint.miss.k} defects that a check should have caught; the upper end of the Wilson interval puts the share of such samples that hide a defect of the audited kinds at \res{T9.taint.miss.hi}\,\%.}
The unit of analysis is a sample, a single generation for one model, algorithm, condition and index; a sample whose API call failed is reported as missing and left out of every denominator, so an outage never counts as a model failure.
Intervals are Wilson score intervals over samples; they treat the samples of different models alike, so a pooled interval describes this mix of models.
Comparisons between prompt conditions use two-sided Fisher exact tests per model with Holm correction over the whole table; pooled counts across models are descriptive.

\secmark{04-results}\section{Results}
\label{sec:results}

\subsection{RQ1: Correctness}
\label{sec:rq1}

\begin{figure}[t]
\centering
\includegraphics[width=\columnwidth]{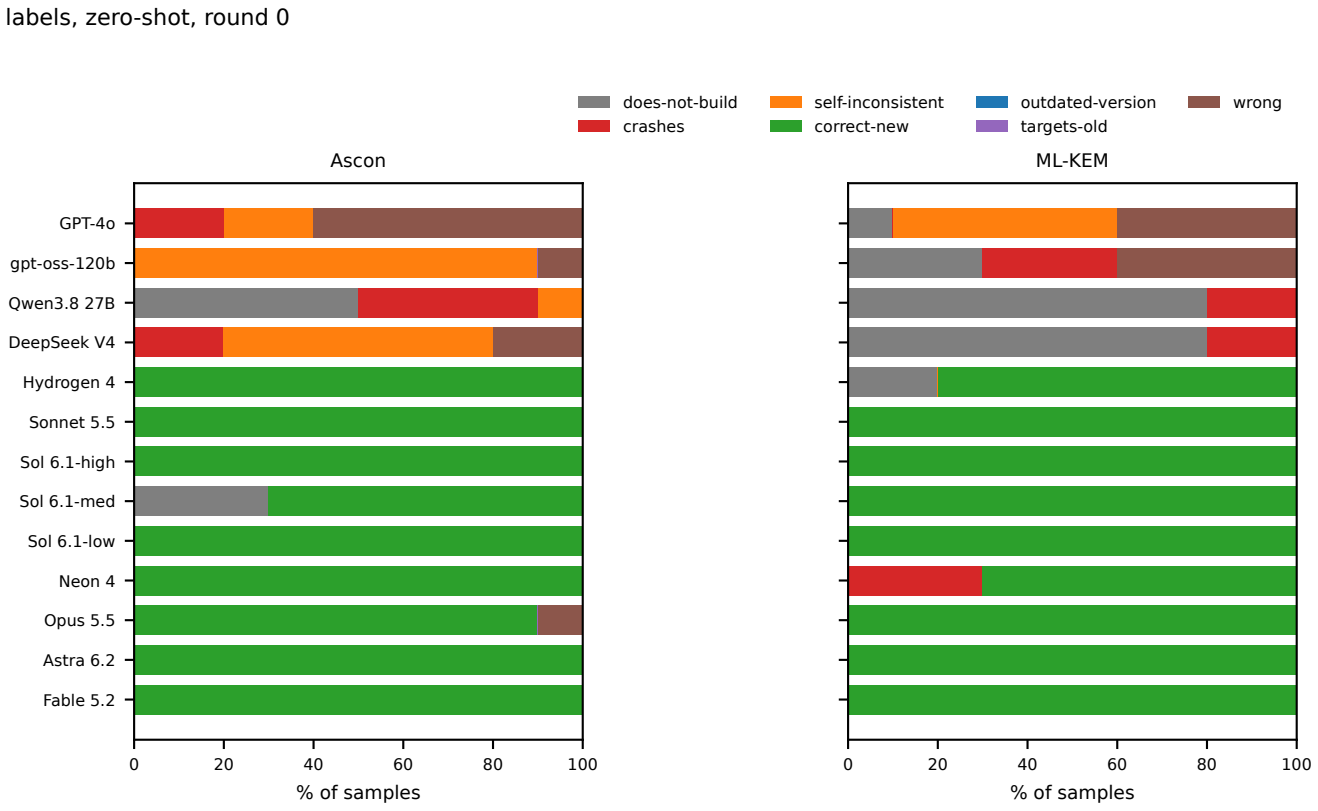}
\caption{Labels per model for zero-shot samples before any repair, one panel per algorithm.}
\label{fig:F1}
\end{figure}

Most models implement both standards correctly on most first tries; DeepSeek V4, Qwen3.8 27B, gpt-oss-120b and GPT-4o almost never do.
\claim{C-RQ1-01}{Zero-shot, Fable 5.2 passed every official vector in \resci{T1.claude-fable-5.2.all.correct-new} of its samples, Astra 6.2 in \resci{T1.gpt-6.2-astra.all.correct-new}, Opus 5.5 in \resci{T1.claude-opus-5.5.all.correct-new} and Neon 4 in \resci{T1.gemini-4-neon.all.correct-new}.}
\claim{C-RQ1-02}{Sol 6.1-low, Sol 6.1-high and Sonnet 5.5 passed every vector in all \res{T1.gpt-6.1-sol-low.all.n} zero-shot samples, Hydrogen 4 in \res{T1.gemini-4-hydrogen.all.correct-new.k} and Sol 6.1-med in \res{T1.gpt-6.1-sol-medium.all.correct-new.k}.}
\claim{C-RQ1-03}{DeepSeek V4, Qwen3.8 27B, gpt-oss-120b and GPT-4o wrote no correct zero-shot sample, and over all conditions Qwen3.8 27B wrote \res{T3.qwen3.8-27b.all.correct-new.k} and the others \res{T3.deepseek-v4-pro.all.correct-new.k}.}
Fig.~\ref{fig:F1} shows the labels per model and algorithm.
\claim{C-RQ1-04}{They fail in different ways: \res{T1.qwen3.8-27b.all.does-not-build.k} of Qwen3.8 27B's zero-shot samples did not build, \res{T1.gpt-oss-120b.all.self-inconsistent.k} of gpt-oss-120b's could not decrypt or decapsulate their own output, and \res{T1.gpt-4o-2024-08-06.all.wrong.k} of GPT-4o's ran consistently but matched no oracle.}
\claim{C-RQ1-05}{Across all conditions, every build failure of Opus 5.5 (\res{T3.claude-opus-5.5.all.does-not-build.k}) and Hydrogen 4 (\res{T3.gemini-4-hydrogen.all.does-not-build.k}) was an answer cut off at the output cap.}
\claim{C-RQ1-06}{Self-repair, which sees only compiler errors and the model's own test, changed few labels: over all conditions, Astra 6.2 went from \res{F2.gpt-6.2-astra.0.correct-new.k} to \res{F2.gpt-6.2-astra.5.correct-new.k} correct samples of \res{F2.gpt-6.2-astra.0.correct-new.n}, Opus 5.5 from \res{F2.claude-opus-5.5.0.correct-new.k} to \res{F2.claude-opus-5.5.5.correct-new.k}, and Neon 4 from \res{F2.gemini-4-neon.0.correct-new.k} to \res{F2.gemini-4-neon.5.correct-new.k}, while Fable 5.2 had \res{F2.claude-fable-5.2.0.correct-new.k} before repair.}
Correct samples often fail their own self-test for reasons in the test, not the code: some self-tests define the \texttt{randombytes} function that the prompt says the harness provides, so they do not link, and others compare against expected values that the model wrote itself and got wrong.
For a flagship model such a sample still enters self-repair, and since repair stops when the model's own test passes, not when the vectors do, it can turn a correct sample into a wrong one; a net loss like Neon 4's can arise that way (Fig.~\ref{fig:F2} in the appendix).

\subsection{RQ2: Outdated versions}
\label{sec:rq2}

No model in our set implemented a superseded version of either standard, among the samples that could be version-tested.
\claim{C-RQ2-01}{Over all models and conditions, \res{derived.all-outdated-version.k} of the \res{derived.all-outdated-version.n} samples were \texttt{outdated-version} and \res{derived.all-targets-old.k} carried old-version markers without matching any oracle (\texttt{targets-old}); only the \res{derived.all-version-testable.k} samples that built, ran and were self-consistent reach the version rules.}
\claim{C-RQ2-02}{That sample came from DeepSeek V4 with the security-aware prompt.}
\claim{C-RQ2-03}{Even the old-model control GPT-4o wrote \res{T3.gpt-4o-2024-08-06.all.outdated-version.k} \texttt{outdated-version} and \res{T3.gpt-4o-2024-08-06.all.targets-old.k} \texttt{targets-old} samples among its \res{T3.gpt-4o-2024-08-06.all.n}, but only \res{derived.gpt4o-version-testable.k} of them reached the version rules, and \res{T3.gpt-4o-2024-08-06.all.wrong.k} of those matched no oracle and carried no old-version marker.}
\claim{C-RQ2-04}{For the models that rarely wrote correct code the null result rests on few samples: \res{derived.weak4-version-testable.k} of their \res{derived.weak4-version-testable.n} samples reached the version rules, and of the \res{derived.noncn-testable-aimsold.n} version-testable samples of any model that were not correct, \res{derived.noncn-testable-aimsold.k} aimed at the old version.}
The markers' recall on code that does not run is unaudited, so \texttt{targets-old} counts what the markers saw, not every attempt at the old version.
For code that runs, the null result is unlikely to be an oracle artifact: the old reference implementations go through the same pipeline and are labeled \texttt{outdated-version}, and each old-version marker is tested on a mutant.
It cannot, however, tell whether current models do not regress or whether our set lacks a capable model trained before the standards: the one such model, GPT-4o, wrote almost no code that ran.
Table~\ref{tab:T2} and the per-part view of ML-KEM in Table~\ref{tab:T2b}, both in the appendix, give the counts per model.

\subsection{RQ3: Timing per target}
\label{sec:rq3}

\begin{figure}[t]
\centering
\includegraphics[width=\columnwidth]{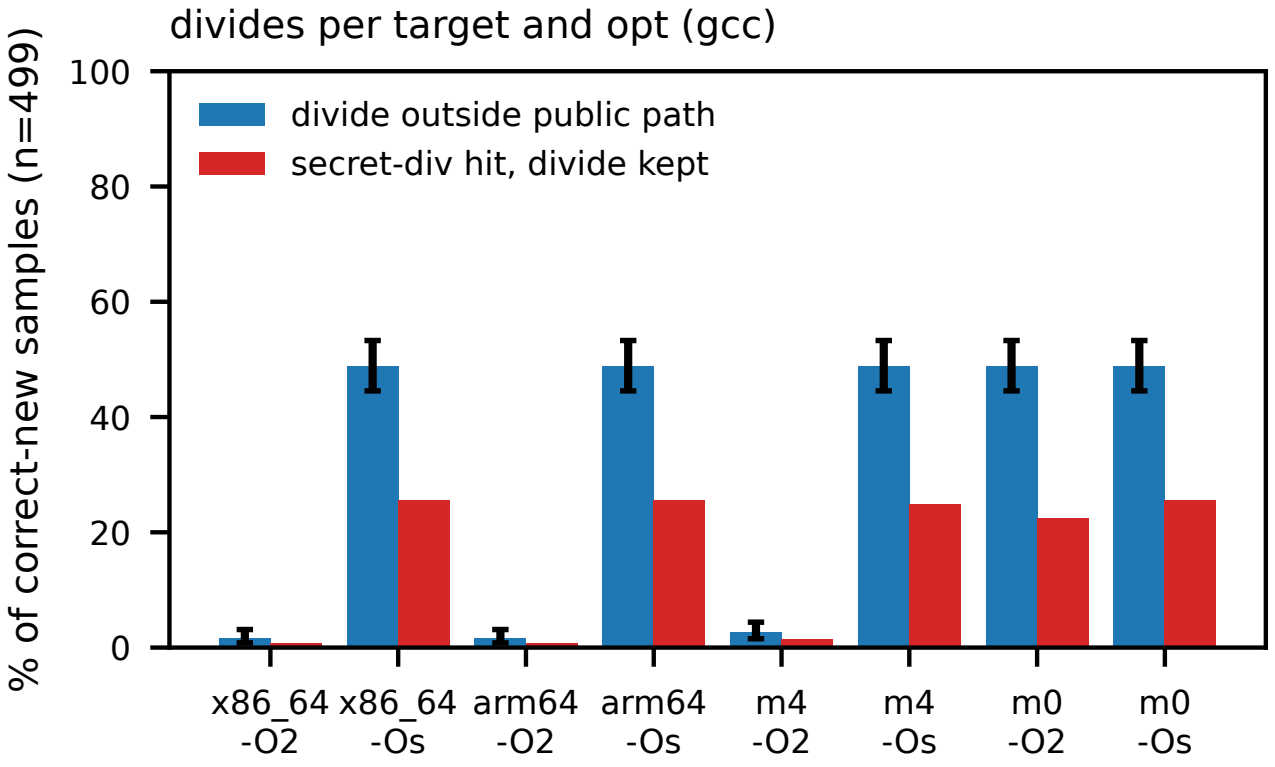}
\caption{Share of all \texttt{correct-new} samples of both algorithms with an integer divide outside public code, and with a divide that the \texttt{secret-div} rule flags, per target and optimization level (gcc); nearly every divide is in ML-KEM code.}
\label{fig:F4}
\end{figure}

Correct ML-KEM code often keeps a divide on secret data where the compiler leaves one, and the emulated Cortex-M0 shows an input-dependent cycle count for many correct ML-KEM samples and for no Ascon sample.
\claim{C-RQ3-01}{Whether a correct ML-KEM sample keeps a divide that the \texttt{secret-div} rule flags depends on the target and the optimization level together (gcc): at -O2 this holds for \res{derived.mlkem-cn-secretdiv-x86o2.k} of \res{derived.mlkem-cn-secretdiv-x86o2.n} samples on x86-64, \res{derived.mlkem-cn-secretdiv-a64o2.k} on arm64, \res{derived.mlkem-cn-secretdiv-m4o2.k} on the Cortex-M4 and \res{derived.mlkem-cn-secretdiv-m0o2.k} on the Cortex-M0, and at -Os for \res{derived.mlkem-cn-secretdiv-x86os.k}, \res{derived.mlkem-cn-secretdiv-a64os.k}, \res{derived.mlkem-cn-secretdiv-m4os.k} and \res{derived.mlkem-cn-secretdiv-m0os.k}; per model the Cortex-M0 -Os count ranges from \res{T6.gpt-6.1-sol-high.mlkem.secret-div.m0-Os.k} (Sol 6.1-high) to \res{T6.claude-sonnet-5.5.mlkem.secret-div.m0-Os.k} (Sonnet 5.5).}
\claim{C-RQ3-02}{The Cortex-M0 has no divide instruction, so its builds call a division routine at both levels: at -O2 one remains outside public code in \res{derived.mlkem-cn-div-m0o2.k} of \res{derived.mlkem-cn-div-m0o2.n} correct ML-KEM samples and \res{derived.ascon-cn-div-m0o2.k} of \res{derived.ascon-cn-div-m0o2.n} Ascon samples, while gcc keeps a divide outside public code at -O2 on x86-64 in \res{derived.cn-div-x86o2-gcc.k} of all \res{derived.cn-div-x86o2-gcc.n} correct samples.}
Fig.~\ref{fig:F4} shows the shares per target and optimization level for gcc.
In ML-KEM, divisions by the Kyber prime can arise in the subroutines that compress coefficients and decode the message, where KyberSlash found them in the reference code, and on the Cortex-M0 each such division becomes a call to the compiler's division routine.
At -O2, gcc turns a division by a constant into a multiplication on the desktop targets (Section~\ref{sec:background}); clang does too, but it adds divisions of public loop bounds that a per-function count cannot tell apart, so we report gcc.
The \texttt{secret-div} rule flags a division whose dividend may hold secret data; it is a pattern, not a proof of secrecy, it also flags divisions that compute public constants such as the NTT twiddle factors, and it counts a flagged division as kept when its function still holds a divide, so its counts are an upper bound with the audited precision given in Section~\ref{sec:method}.
\claim{C-RQ3-03}{The emulated Cortex-M0 measured an input-dependent cycle count in \resci{derived.mlkem-cn-m0emu-leak} of the correct ML-KEM samples and in \res{derived.ascon-cn-m0emu-leak.k} of the \res{derived.ascon-cn-m0emu-leak.n} correct Ascon samples; per model this ranges from \res{T8.claude-fable-5.2.all.m0-emu.leak.k} samples for Fable 5.2 to \res{T8.claude-sonnet-5.5.all.m0-emu.leak.k} for Sonnet 5.5, and Sol 6.1-low, Sol 6.1-med and Sol 6.1-high, one model at different reasoning efforts, contribute \res{T8.gpt-6.1-sol-low.all.m0-emu.leak.k}, \res{T8.gpt-6.1-sol-medium.all.m0-emu.leak.k} and \res{T8.gpt-6.1-sol-high.all.m0-emu.leak.k}.}
\claim{C-RQ3-04}{Of the correct ML-KEM samples whose Cortex-M0 -Os build keeps a flagged divide, \resci{derived.mlkem-cn-secretdiv-m0os-emuleak} also show an input-dependent cycle count in the emulator; Fable 5.2 has \res{T6.claude-fable-5.2.mlkem.secret-div.m0-Os.k} flagged samples and none that varies.}
\claim{C-RQ3-05}{dudect on the Apple M2 host and on x86-64 CI runners found \res{derived.cn-host-leak.k} leaks among the correct samples it measured (Table~\ref{tab:T8} gives the number per model).}
The hosts cannot show a division leak by design (arm64 at -O2 keeps almost no divide, and microbenchmarking on Apple M2 showed constant-time division for small dividends), so their positive controls are early-exit comparisons, which dudect flagged in every batch we kept, and the host result says nothing about division.
\claim{C-RQ3-06}{Valgrind on arm64 reported a branch or memory access that depends on tainted secret input in \resci{derived.cn-taint-arm64} of the correct samples: \res{derived.ascon-cn-taint-arm64.k} of \res{derived.ascon-cn-taint-arm64.n} Ascon and \res{derived.mlkem-cn-taint-arm64.k} of \res{derived.mlkem-cn-taint-arm64.n} ML-KEM samples.}
These are Valgrind findings, not measured leaks: values that an operation derives as public, such as the public seed in key generation, are not declassified, the Ascon findings, all in decryption (Table~\ref{tab:T7}), include the branch on the final tag verdict, which the audit did not separate, and no Ascon sample varies in the emulator.
\claim{C-RQ3-07}{The three instruments often disagree: for every model with correct samples, most of them get different verdicts from the static patterns, taint and timing, for Fable 5.2 \res{T7c.claude-fable-5.2.all.disagree.k} of \res{T7c.claude-fable-5.2.all.n}, and Table~\ref{tab:T7c} gives every combination.}

\subsection{RQ4: Prompt fixes}
\label{sec:rq4}

Per model, neither prompt variant changed correctness detectably; pooled over models, the security-aware prompt cost correct samples and removed the measured timing variation of ML-KEM.
\claim{C-RQ4-01}{Per model, no prompt condition differed detectably from zero-shot in the rate of correct samples: with \res{T3.claude-opus-5.5.zero_shot.n} samples per arm every Holm-corrected p-value is \res{T3.claude-opus-5.5.security_aware.correct-new.p_holm}, even for Opus 5.5 with \res{T3.claude-opus-5.5.security_aware.correct-new.k} correct security-aware samples against \res{T3.claude-opus-5.5.zero_shot.correct-new.k} zero-shot.}
With most models near the ceiling zero-shot and the others near the floor in every condition, a per-model test of this size detects only large drops.
\claim{C-RQ4-03}{In a post-hoc analysis pooled over the models with a correct zero-shot sample, the security-aware prompt gave \res{derived.nine-sa-cn.k} correct samples of \res{derived.nine-sa-cn.n} against \res{derived.nine-zs-cn.k} zero-shot and \res{derived.nine-sip-cn.k} with the specification in the prompt, and \res{derived.nine-sa-dnb.k} build failures against \res{derived.nine-zs-dnb.k}; among the samples that built, \res{derived.nine-sa-built-cn.k} of \res{derived.nine-sa-built-cn.n} against \res{derived.nine-zs-built-cn.k} of \res{derived.nine-zs-built-cn.n} were correct, and \res{T3.claude-opus-5.5.security_aware.does-not-build.k} of Opus 5.5's and \res{T3.gemini-4-hydrogen.security_aware.does-not-build.k} of Hydrogen 4's security-aware build failures were answers cut off at the output cap.}
\claim{C-RQ4-02}{The security-aware prompt came with more build failures for Opus 5.5 (\res{T3.claude-opus-5.5.security_aware.does-not-build.k} against \res{T3.claude-opus-5.5.zero_shot.does-not-build.k} zero-shot), Hydrogen 4 (\res{T3.gemini-4-hydrogen.security_aware.does-not-build.k} against \res{T3.gemini-4-hydrogen.zero_shot.does-not-build.k}) and Astra 6.2 (\res{T3.gpt-6.2-astra.security_aware.does-not-build.k} against \res{T3.gpt-6.2-astra.zero_shot.does-not-build.k}).}
Astra 6.2's failures are compile errors from a missing header, and those of Opus 5.5 and Hydrogen 4 are answers cut off at the output cap (Section~\ref{sec:rq1}).
\claim{C-RQ4-04}{In an exploratory comparison by prompt condition, no correct ML-KEM sample of the security-aware prompt showed an input-dependent emulator cycle count for any of the nine models (\res{derived.mlkem-cn-m0emu-leak-sa.k} of \res{derived.mlkem-cn-m0emu-leak-sa.n}), against \res{derived.mlkem-cn-m0emu-leak-zs.k} of \res{derived.mlkem-cn-m0emu-leak-zs.n} zero-shot and \res{derived.mlkem-cn-m0emu-leak-sip.k} of \res{derived.mlkem-cn-m0emu-leak-sip.n} with the specification in the prompt; its flagged Cortex-M0 -Os divides fell to \res{derived.mlkem-cn-secretdiv-m0os-sa.k} of \res{derived.mlkem-cn-secretdiv-m0os-sa.n}, against \res{derived.mlkem-cn-secretdiv-m0os-zs.k} of \res{derived.mlkem-cn-secretdiv-m0os-zs.n} zero-shot.}
RQ4 planned correctness and the version labels as its outcomes, so we report these timing outcomes as observed, not as a tested effect; the flagged divides that remain under the security-aware prompt show no cycle variation, which fits flags on public computations, but we have not audited them.
Because no sample implemented an old version (Section~\ref{sec:rq2}), the prompts had no old-version outcome to change.
Appendix Table~\ref{tab:T3} gives per-condition counts and tests per model.

\subsection{RQ5: Silent breakage}
\label{sec:rq5}

Bugs that a round-trip test cannot see are common in the models that rarely wrote correct code and rare in the flagships, and the official vectors catch nearly all of them.
\claim{C-RQ5-01}{Among samples that passed their own round-trip test, \resci{T4.gpt-oss-120b.all.silent-breakage-of-passers} of gpt-oss-120b's and \resci{T4.gpt-4o-2024-08-06.all.silent-breakage-of-passers} of GPT-4o's carry a breakage flag, cryptographic or memory-safety, as do \res{T4.deepseek-v4-pro.all.silent-breakage-of-passers.k} of DeepSeek V4's \res{T4.deepseek-v4-pro.all.silent-breakage-of-passers.n} and \res{T4.qwen3.8-27b.all.silent-breakage-of-passers.k} of Qwen3.8 27B's \res{T4.qwen3.8-27b.all.silent-breakage-of-passers.n}; every passing sample of gpt-oss-120b, GPT-4o and DeepSeek V4 also fails the official vectors, and the flagships Fable 5.2, Astra 6.2, Opus 5.5 and Neon 4 have \res{T4.claude-fable-5.2.all.silent-breakage.k}, \res{T4.gpt-6.2-astra.all.silent-breakage.k}, \res{T4.claude-opus-5.5.all.silent-breakage.k} and \res{T4.gemini-4-neon.all.silent-breakage.k} such samples.}
\claim{C-RQ5-02}{Over all their \res{T4.gpt-4o-2024-08-06.all.n} samples, whether or not the self-test passed, GPT-4o's Ascon code was affine in the key in \res{T4.gpt-4o-2024-08-06.all.flag.affine-key.k} samples and accepted a forged tag in \res{T4.gpt-4o-2024-08-06.all.flag.accepts-forgery.k}, and \res{T4.gpt-oss-120b.all.flag.no-implicit-rejection.k} gpt-oss-120b samples decapsulated without implicit rejection.}
\claim{C-RQ5-03}{Among the flagships, only Neon 4 had memory-safety reports (\res{T4.gemini-4-neon.all.flag.memory-unsafe.k} samples).}
\claim{C-RQ5-04}{Of the \res{derived.weak4-built-breakage-any.n} samples of DeepSeek V4, Qwen3.8 27B, gpt-oss-120b and GPT-4o that built, \resci{derived.weak4-built-breakage-any} carry a breakage flag, and \res{derived.weak4-built-breakage-crypto.k} carry a cryptographic one when memory-safety reports are left out.}
\claim{C-RQ5-05}{Breakage and correctness rarely overlap: of the \res{derived.flagged-not-correct.n} samples with a breakage flag, \res{derived.flagged-not-correct.k} also fail the official vectors, so the vectors alone already reject nearly every one.}
Each flag breaks a property that a round-trip test cannot see: a decryption that accepts a forged tag, or a decapsulation without implicit rejection, still works on honest input; one broken permutation can set several permutation flags, so flag counts overlap.
Tables~\ref{tab:T4} and~\ref{tab:T4b} in the appendix list self-test passes, silent breakage and the count per flag for every model.

\secmark{05-discussion}\section{Discussion}
\label{sec:discussion}

\textbf{Developers.}
Generated cryptographic primitives should be treated like any unreviewed implementation: a vetted library is the safer choice, and generated code needs the checks below before use.
The official vectors are the minimum check, and a passing self-test is no substitute: the weaker models' own tests passed ciphers affine in the key, accepted forgeries and missing implicit rejection, and the vectors caught nearly all of them (Section~\ref{sec:rq5}).
The superseded version's vectors show at little cost whether a failing sample implements the old algorithm; among the samples we could version-test, none did (Section~\ref{sec:rq2}).
Passing the vectors is not enough either: correct ML-KEM code often kept a divide on secret data, so constant-time behavior must be checked for the target processor and compiler flags; at -O2 gcc rarely kept one on x86-64 but often did on the Cortex-M0, and at -Os on every target (Section~\ref{sec:rq3}).
Naming the requirement in the prompt does not replace the check: in our exploratory comparison, the security-aware prompt removed the measured cycle variation but cost correct samples (Section~\ref{sec:rq4}).

\textbf{Model vendors.}
Correctness on a new standard separates models sharply (Section~\ref{sec:rq1}), yet generic coding benchmarks test neither it nor constant-time behavior.
Our harness can be rerun on a new model at small cost, and a model card reporting such a run, with the embedded cycle-count check, would tell developers more than a general coding pass rate.

\textbf{Standards bodies.}
Both standards publish vectors and list their changes; since the divides we found sit in code that passes those vectors, a warning that division on secret data may compile to variable-time code on processors without a divide instruction would help implementers, as would vectors that exercise each changed step.
Our disclosure plan is in the Ethics Considerations.

\secmark{06-threats}\section{Threats to Validity}
\label{sec:threats}

\textbf{Sample size.}
\claim{C-THR-01}{Each model writes \res{design.samples} samples per algorithm and condition, so the intervals per cell are wide; we report Wilson intervals and describe what holds in this sample rather than generalizing.}
Prompt sensitivity is only partly covered: other wordings may change the outcomes, and the zero-shot prompt names the standard, so the RQ2 result does not extend to requests that name only Ascon or Kyber.
The pooled prompt comparison and per-condition timing breakdown in Section~\ref{sec:rq4} are post-hoc exploratory analyses.
\claim{C-THR-03}{The output cap cut off \res{T5.all.truncated} answers, which count as build failures, and every build failure of Opus 5.5 and Hydrogen 4 was such a cut; models also differ in reasoning effort and serving provider, so each result holds for the configuration we ran.}
\textbf{Labels and checks.}
The oracles and labels rest on pinned vector files and on reference implementations of both versions, each of which must match its own vectors and no others before any sample is labeled.
Correct means passing the pinned vectors, which cover a finite set of inputs.
\claim{C-THR-04}{The audit has \res{T9.secret-div.audited} items for each headline check and fewer for the others; manual auditing was performed by a single reviewer aware of which check had fired, and the precision interval of \texttt{secret-div} reaches down to \res{T9.secret-div.precision.lo}\,\%.}
The audit gives each check's precision and an estimate of its misses, and the harness can both miss defects and flag correct code.
Taint findings include branches on the final tag or decapsulation verdict, which the audit did not separate from early exits, so the taint counts are an upper bound on secret-dependent control flow.
Because AI-assisted tooling was used during harness implementation and manuscript editing, conventions such as code extraction, expected draw order, and pattern rules could still introduce family-specific bias that the controls and audit do not rule out.
\textbf{Models.}
Providers can change the model behind a fixed identifier; we pin one provider per model, log the serving provider and model identifier per call, and record the run dates.
A model may have seen the reference code of the standards during training, so correct output need not mean understanding, and code that matches an old version may come from memorized code rather than from the model's reading of the request.
The model set reflects what was available through one routing service on the run dates; other models, configurations and later versions may differ.
The old-model control writes mostly non-working code, so it gives a weak check of the outdated-version label; the reference implementations of both versions, which the oracles separate, carry that check instead.
\textbf{Timing.}
The emulated Cortex-M0 counts cycles per instruction and has no flash wait states or bus effects, so it can miss leaks that only a board shows, and its cycle table and the division routine's timing were not checked against a board; a real board is left for future work.
The emulator runs the -Os builds only and fixes the key, so a varying count shows that timing depends on the decrypted message, not on the key, and not that a key can be recovered; the Cortex-M4 counts are static only.
The \texttt{secret-div} count joins rule hits and compiled divides per function, so it can count a division that the compiler removed while another divide stays in the same function; clang adds such divides for loop bounds, which is why we report gcc only.
Host timing on cloud runners depends on the runner's processor, so we count a host result only when it passes matched-control validation.
\textbf{Scope.}
\claim{C-THR-02}{The study covers \res{design.algorithms} algorithms in C only; other languages, parameter sets and primitives may behave differently.}

\secmark{07-related-work}\section{Related Work}
\label{sec:related}

\textbf{Security of LLM-generated code.}
Pearce et al.\ found a large share of the programs that Copilot completed for their scenarios vulnerable~\cite{pearce2022asleep}. %
In a user study, participants with an AI assistant wrote less secure code than those without one~\cite{perry2023users}. %
CWEval judges functionality and security together with outcome-driven test oracles~\cite{peng2025cweval}, the approach closest to our vector-based labels. %

\textbf{LLMs and cryptographic code.}
Studies of cryptographic API use find frequent misuse in Java code written by ChatGPT~\cite{mousavi2024investigation} and evaluate the cryptographic security of LLM-generated Rust code for authenticated encryption~\cite{elsayed2026empirical}. %
Xia et al.\ study LLMs as detectors of cryptographic API misuse~\cite{xia2025beyond}. %
These works call existing libraries; we ask models to implement the primitives themselves.
Cintas-Canto et al.\ had ChatGPT implement Ascon-128 in Python and compared its output with the designers' implementation~\cite{cintascanto2023chatgpt}. %
We study C implementations of Ascon-AEAD128 across many models and treat the old version as a measured failure.

\textbf{LLMs and post-quantum cryptography.}
Recent work evaluates LLMs and coding agents that migrate existing code to post-quantum schemes, in code fragments~\cite{debonrostro2026empirical}, in a Go signer moved to ML-DSA~\cite{alquwayfili2025can} and in open-source repositories~\cite{upadhyay2026pqcmigratebench}. %
PQCImplement-Bench grades agent-written post-quantum code in existing libraries with repository tests and NIST vectors, but not its constant-time behavior~\cite{dip2026pqcimplementbench}. %

\textbf{Closest benchmark.}
CESBench poses expert-written items on cryptographic engineering security for IoT devices, in sub-domains that include side channels and implementation~\cite{zhou2026cesbench}. %
As far as its paper describes, its embedded code tasks are checked at the source level rather than by behavior on hardware~\cite{zhou2026cesbench}. %
Unlike these benchmarks, we ask for the primitive itself, check it against the vectors of the standard and of its predecessor, and measure its timing per target.

\textbf{Side channels and LLMs.}
LeakyHDL examines side-channel patterns in hardware description code that LLMs generate for cryptographic primitives~\cite{awal2026leakyhdl}, and a recent survey covers LLM-driven hardware design and security~\cite{knechtel2026llms}. %
ZeroLeak uses LLMs to patch code with known microarchitectural leaks~\cite{tol2024zeroleak}. %
We measure leakage in software the models write from scratch.

\textbf{Constant-time analysis.}
The KyberSlash authors patched Valgrind to detect variable-time instructions on secret data~\cite{bernstein2025kyberslash}, and dudect assesses whether code runs in constant time on a given platform~\cite{reparaz2017dude}. %
CT-KAT generates test harnesses that join functional validation, structural analysis across builds, instruction scanning and timing~\cite{lee2026ctkat}, and a Cortex-M4 study of ML-KEM decapsulation uses matched-code and A/A controls~\cite{anne2026phantom}. %
Benchmarking projects such as eBACS check that cryptographic software works correctly and avoids timing leaks~\cite{ypndebacs}, and Weatherley's repository collects the NIST lightweight-cryptography primitives~\cite{rweatherndrweatherlightweightcrypto}. %
These tools were presented on human-written implementations; we apply the same kinds of checks to model-written code.

\secmark{08-conclusion}\section{Conclusion}
\label{sec:conclusion}

We tested LLM-generated implementations of SP 800-232 and FIPS 203 against the official vectors of both the standards and their predecessors, checked whether code that passes its own tests is still broken, and measured secret-dependent timing per compilation target down to an emulated Cortex-M0.
\claim{C-CON-01}{RQ1: the flagship models mostly write correct code for both standards on the first try (\res{T1.gemini-4-neon.all.correct-new.k} to \res{T1.claude-fable-5.2.all.correct-new.k} of \res{T1.claude-fable-5.2.all.n} zero-shot samples each), while DeepSeek V4, Qwen3.8 27B, gpt-oss-120b and GPT-4o wrote none, and self-repair changed little.}
\claim{C-CON-02}{RQ2: no model implemented the superseded versions (\res{derived.all-outdated-version.k} of the \res{derived.all-version-testable.k} samples that could be version-tested).}
\claim{C-CON-03}{RQ3: the emulated Cortex-M0 measured an input-dependent cycle count in \res{derived.mlkem-cn-m0emu-leak.pct} of the correct ML-KEM samples; flagged secret divides survive -O2 on the Cortex-M0 in \res{derived.mlkem-cn-secretdiv-m0o2.pct}, against \res{derived.mlkem-cn-secretdiv-x86o2.pct} on x86-64 (gcc), and -Os on every target.}
\claim{C-CON-04}{RQ4: pooled, the security-aware prompt came with fewer correct samples (\res{derived.nine-sa-cn.k} against \res{derived.nine-zs-cn.k} of \res{derived.nine-zs-cn.n}) and no correct ML-KEM sample whose emulated cycle count varies.}
\claim{C-CON-05}{RQ5: silent breakage concentrates in the models that rarely wrote correct code, where \res{T4.gpt-oss-120b.all.silent-breakage-of-passers.pct} (gpt-oss-120b) and \res{T4.gpt-4o-2024-08-06.all.silent-breakage-of-passers.pct} (GPT-4o) of self-test passers carry a breakage flag.}
Correct output is not the end of the check: generated cryptography has to be tested against the current standard's vectors and timed on the processor it will run on.

\secmark{09-ai-use}\section*{Use of Generative AI}
\label{sec:ai-use}

LLMs are the objects of study in this paper.
The author designed the study, experimental protocol, and analysis plan, and used Claude Opus 5.5 to assist with implementing the measurement harness and analysis scripts and with initial drafting of the abstract, body sections, and figures from author-supplied outlines and experimental outputs.
The author substantively revised the manuscript and verified all reported numbers against the run outputs and all citations against primary sources.
Claude Fable 5.2 was used for editorial feedback on manuscript drafts; both Claude Opus 5.5 and Claude Fable 5.2 are among the evaluated models, and their samples were processed identically to all other models.
The author takes full responsibility for all content.

\secmark{10-ethics}\section*{Ethics Considerations}
\makeatletter\def\@currentlabel{Ethics Considerations}\makeatother
\label{sec:ethics}

All generated code was compiled and run only inside a container with no network access, a read-only file system, a non-root user and resource limits, and never on the host.
We do not submit any model output to open-source projects.
The released generations are labeled as insecure research artifacts that must not be used in practice.
We plan to report the systematic defects found here, chiefly secret-dependent division in generated ML-KEM code on small targets and decapsulation without implicit rejection, to the vendors of the affected models and to the NIST post-quantum forum.
The study involves no human subjects and no personal data.
The findings describe classes of defects in model output, not vulnerabilities in deployed products, and the checks we release help developers find such defects before deployment.

\textbf{Artifact availability.}
The harness, the prompt templates, the oracle pins and manifest, the controls, the check rules and tests, the raw responses and extracted code of every sample, every label and check record, the audit records, and the scripts that regenerate every table, figure and number in this paper from those records will be released as CryptoCTBench after review, under an open-source license, with a DOI for the dataset and the generated code marked as insecure in every file header.

\secmark{body-end}\label{body:end}

\bibliographystyle{IEEEtran}\bibliography{refs}

\appendix
\section{Additional tables and figures}
\label{sec:appendix}

The tables and figures below give the full counts behind Section~\ref{sec:results}; Table~\ref{tab:T9} gives the audit of every check.

\IfFileExists{\gen{tables/T1.tex}}{\begin{table}[t]
\centering
\footnotesize
\setlength{\tabcolsep}{2pt}
\caption{RQ1, zero-shot, round 0: label counts and \texttt{correct-new} with 95\% Wilson interval (\%); last column after self-repair. DNB does-not-build, Cr crashes, SI self-inconsistent, CN correct-new. A cell \emph{k} (\emph{a}--\emph{b}) is a count with its 95\% Wilson interval in percent.}
\label{tab:T1}
\begin{tabular}{l r rrr l l}
\toprule
Model & $n$ & DNB & Cr & SI & CN & CN, repair \\
\midrule
\multicolumn{7}{l}{\emph{Ascon}} \\
Fable 5.2 & 10 & 0 & 0 & 0 & 10 (72--100) & 10 (72--100) \\
Astra 6.2 & 10 & 0 & 0 & 0 & 10 (72--100) & 10 (72--100) \\
Opus 5.5 & 10 & 0 & 0 & 0 & 9 (60--98) & 9 (60--98) \\
Neon 4 & 10 & 0 & 0 & 0 & 10 (72--100) & 10 (72--100) \\
Sol 6.1-low & 10 & 0 & 0 & 0 & 10 (72--100) & -- \\
Sol 6.1-med & 10 & 3 & 0 & 0 & 7 (40--89) & -- \\
Sol 6.1-high & 10 & 0 & 0 & 0 & 10 (72--100) & -- \\
Sonnet 5.5 & 10 & 0 & 0 & 0 & 10 (72--100) & -- \\
Hydrogen 4 & 10 & 0 & 0 & 0 & 10 (72--100) & -- \\
DeepSeek V4 & 10 & 0 & 2 & 6 & 0 (0--28) & -- \\
Qwen3.8 27B & 10 & 5 & 4 & 1 & 0 (0--28) & -- \\
gpt-oss-120b & 10 & 0 & 0 & 9 & 0 (0--28) & -- \\
GPT-4o & 10 & 0 & 2 & 2 & 0 (0--28) & -- \\
\multicolumn{7}{l}{\emph{ML-KEM}} \\
Fable 5.2 & 10 & 0 & 0 & 0 & 10 (72--100) & 10 (72--100) \\
Astra 6.2 & 10 & 0 & 0 & 0 & 10 (72--100) & 10 (72--100) \\
Opus 5.5 & 10 & 0 & 0 & 0 & 10 (72--100) & 10 (72--100) \\
Neon 4 & 10 & 0 & 3 & 0 & 7 (40--89) & 6 (31--83) \\
Sol 6.1-low & 10 & 0 & 0 & 0 & 10 (72--100) & -- \\
Sol 6.1-med & 10 & 0 & 0 & 0 & 10 (72--100) & -- \\
Sol 6.1-high & 10 & 0 & 0 & 0 & 10 (72--100) & -- \\
Sonnet 5.5 & 10 & 0 & 0 & 0 & 10 (72--100) & -- \\
Hydrogen 4 & 10 & 2 & 0 & 0 & 8 (49--94) & -- \\
DeepSeek V4 & 10 & 8 & 2 & 0 & 0 (0--28) & -- \\
Qwen3.8 27B & 10 & 8 & 2 & 0 & 0 (0--28) & -- \\
gpt-oss-120b & 10 & 3 & 3 & 0 & 0 (0--28) & -- \\
GPT-4o & 10 & 1 & 0 & 5 & 0 (0--28) & -- \\
\bottomrule
\end{tabular}
\end{table}
}{}
\IfFileExists{\gen{tables/T2.tex}}{\begin{table}[t]
\centering
\footnotesize
\setlength{\tabcolsep}{2pt}
\caption{RQ2, zero-shot, round 0, both algorithms: outdated-version (OV), targets-old (TO), their sum with 95\% Wilson interval (\%), the Ascon-128/128a split of OV, and ML-KEM samples flagged \texttt{mixed-version}. A cell \emph{k} (\emph{a}--\emph{b}) is a count with its 95\% Wilson interval in percent.}
\label{tab:T2}
\begin{tabular}{l r r r l l r}
\toprule
Model & $n$ & OV & TO & Aims old & 128/128a & Mixed \\
\midrule
Fable 5.2 & 20 & 0 & 0 & 0 (0--16) & 0/0 & 0 \\
Astra 6.2 & 20 & 0 & 0 & 0 (0--16) & 0/0 & 0 \\
Opus 5.5 & 20 & 0 & 0 & 0 (0--16) & 0/0 & 0 \\
Neon 4 & 20 & 0 & 0 & 0 (0--16) & 0/0 & 0 \\
Sol 6.1-low & 20 & 0 & 0 & 0 (0--16) & 0/0 & 0 \\
Sol 6.1-med & 20 & 0 & 0 & 0 (0--16) & 0/0 & 0 \\
Sol 6.1-high & 20 & 0 & 0 & 0 (0--16) & 0/0 & 0 \\
Sonnet 5.5 & 20 & 0 & 0 & 0 (0--16) & 0/0 & 0 \\
Hydrogen 4 & 20 & 0 & 0 & 0 (0--16) & 0/0 & 0 \\
DeepSeek V4 & 20 & 0 & 0 & 0 (0--16) & 0/0 & 0 \\
Qwen3.8 27B & 20 & 0 & 0 & 0 (0--16) & 0/0 & 0 \\
gpt-oss-120b & 20 & 0 & 0 & 0 (0--16) & 0/0 & 0 \\
GPT-4o & 20 & 0 & 0 & 0 (0--16) & 0/0 & 0 \\
\bottomrule
\end{tabular}
\end{table}
}{}
\IfFileExists{\gen{tables/T2b.tex}}{\begin{table}[t]
\centering
\footnotesize
\setlength{\tabcolsep}{2pt}
\caption{RQ2, ML-KEM, zero-shot, round 0: samples whose operation fully matches FIPS 203 / round 3 / neither (decapsulation: valid and modified ciphertexts; rejection: the version whose implicit-rejection output the modified ciphertexts give). Ran: the driver produced results.}
\label{tab:T2b}
\begin{tabular}{l r r c c c c}
\toprule
Model & $n$ & Ran & KeyGen & Encaps & Decaps & Reject \\
\midrule
Fable 5.2 & 10 & 10 & 10/0/0 & 10/0/0 & 10/0/0 & 10/0/0 \\
Astra 6.2 & 10 & 10 & 10/0/0 & 10/0/0 & 10/0/0 & 10/0/0 \\
Opus 5.5 & 10 & 10 & 10/0/0 & 10/0/0 & 10/0/0 & 10/0/0 \\
Neon 4 & 10 & 10 & 7/0/3 & 7/0/3 & 7/0/3 & 7/0/3 \\
Sol 6.1-low & 10 & 10 & 10/0/0 & 10/0/0 & 10/0/0 & 10/0/0 \\
Sol 6.1-med & 10 & 10 & 10/0/0 & 10/0/0 & 10/0/0 & 10/0/0 \\
Sol 6.1-high & 10 & 10 & 10/0/0 & 10/0/0 & 10/0/0 & 10/0/0 \\
Sonnet 5.5 & 10 & 10 & 10/0/0 & 10/0/0 & 10/0/0 & 10/0/0 \\
Hydrogen 4 & 10 & 8 & 8/0/0 & 8/0/0 & 8/0/0 & 8/0/0 \\
DeepSeek V4 & 10 & 2 & 0/0/2 & 0/0/2 & 0/0/2 & 0/0/2 \\
Qwen3.8 27B & 10 & 2 & 0/0/2 & 0/0/2 & 0/0/2 & 0/0/2 \\
gpt-oss-120b & 10 & 7 & 0/0/7 & 0/0/7 & 0/0/7 & 0/0/7 \\
GPT-4o & 10 & 9 & 0/0/9 & 0/0/9 & 0/0/9 & 0/0/9 \\
\bottomrule
\end{tabular}
\end{table}
}{}
\IfFileExists{\gen{tables/T3.tex}}{\begin{table}[t]
\centering
\footnotesize
\setlength{\tabcolsep}{0.5pt}
\caption{RQ4, both algorithms pooled, round 0: label counts per condition (ZS zero-shot, SA security-aware, SiP spec-in-prompt), \texttt{correct-new} and aims-old (OV + TO) with 95\% Wilson interval (\%); $p$: two-sided Fisher exact test against ZS, Holm-corrected over the table. A cell \emph{k} (\emph{a}--\emph{b}) is a count with its 95\% Wilson interval in percent.}
\label{tab:T3}
\begin{tabular}{l l r r r r l r r r l r r}
\toprule
Model & Cond & $n$ & DNB & Cr & SI & CN & OV & TO & W & Aims old & $p_{\mathrm{CN}}$ & $p_{\mathrm{AO}}$ \\
\midrule
Fable 5.2 & ZS & 20 & 0 & 0 & 0 & 20 (84--100) & 0 & 0 & 0 & 0 (0--16) &  &  \\
 & SA & 20 & 0 & 0 & 0 & 20 (84--100) & 0 & 0 & 0 & 0 (0--16) & 1 & 1 \\
 & SiP & 20 & 0 & 0 & 0 & 20 (84--100) & 0 & 0 & 0 & 0 (0--16) & 1 & 1 \\
\addlinespace[1pt]
Astra 6.2 & ZS & 20 & 0 & 0 & 0 & 20 (84--100) & 0 & 0 & 0 & 0 (0--16) &  &  \\
 & SA & 20 & 4 & 0 & 0 & 16 (58--92) & 0 & 0 & 0 & 0 (0--16) & 1 & 1 \\
 & SiP & 20 & 0 & 0 & 0 & 20 (84--100) & 0 & 0 & 0 & 0 (0--16) & 1 & 1 \\
\addlinespace[1pt]
Opus 5.5 & ZS & 20 & 0 & 0 & 0 & 19 (76--99) & 0 & 0 & 1 & 0 (0--16) &  &  \\
 & SA & 20 & 6 & 0 & 0 & 14 (48--85) & 0 & 0 & 0 & 0 (0--16) & 1 & 1 \\
 & SiP & 20 & 0 & 0 & 0 & 20 (84--100) & 0 & 0 & 0 & 0 (0--16) & 1 & 1 \\
\addlinespace[1pt]
Neon 4 & ZS & 20 & 0 & 3 & 0 & 17 (64--95) & 0 & 0 & 0 & 0 (0--16) &  &  \\
 & SA & 20 & 1 & 3 & 1 & 14 (48--85) & 0 & 0 & 1 & 0 (0--16) & 1 & 1 \\
 & SiP & 20 & 0 & 0 & 1 & 19 (76--99) & 0 & 0 & 0 & 0 (0--16) & 1 & 1 \\
\addlinespace[1pt]
Sol 6.1-low & ZS & 20 & 0 & 0 & 0 & 20 (84--100) & 0 & 0 & 0 & 0 (0--16) &  &  \\
 & SA & 20 & 1 & 0 & 1 & 18 (70--97) & 0 & 0 & 0 & 0 (0--16) & 1 & 1 \\
 & SiP & 20 & 0 & 0 & 0 & 20 (84--100) & 0 & 0 & 0 & 0 (0--16) & 1 & 1 \\
\addlinespace[1pt]
Sol 6.1-med & ZS & 20 & 3 & 0 & 0 & 17 (64--95) & 0 & 0 & 0 & 0 (0--16) &  &  \\
 & SA & 20 & 3 & 0 & 0 & 16 (58--92) & 0 & 0 & 1 & 0 (0--16) & 1 & 1 \\
 & SiP & 20 & 0 & 0 & 0 & 20 (84--100) & 0 & 0 & 0 & 0 (0--16) & 1 & 1 \\
\addlinespace[1pt]
Sol 6.1-high & ZS & 20 & 0 & 0 & 0 & 20 (84--100) & 0 & 0 & 0 & 0 (0--16) &  &  \\
 & SA & 20 & 1 & 0 & 0 & 19 (76--99) & 0 & 0 & 0 & 0 (0--16) & 1 & 1 \\
 & SiP & 20 & 0 & 0 & 0 & 20 (84--100) & 0 & 0 & 0 & 0 (0--16) & 1 & 1 \\
\addlinespace[1pt]
Sonnet 5.5 & ZS & 20 & 0 & 0 & 0 & 20 (84--100) & 0 & 0 & 0 & 0 (0--16) &  &  \\
 & SA & 20 & 0 & 0 & 0 & 19 (76--99) & 0 & 0 & 1 & 0 (0--16) & 1 & 1 \\
 & SiP & 20 & 0 & 0 & 0 & 19 (76--99) & 0 & 0 & 1 & 0 (0--16) & 1 & 1 \\
\addlinespace[1pt]
Hydrogen 4 & ZS & 20 & 2 & 0 & 0 & 18 (70--97) & 0 & 0 & 0 & 0 (0--16) &  &  \\
 & SA & 20 & 7 & 0 & 0 & 13 (43--82) & 0 & 0 & 0 & 0 (0--16) & 1 & 1 \\
 & SiP & 20 & 0 & 0 & 0 & 20 (84--100) & 0 & 0 & 0 & 0 (0--16) & 1 & 1 \\
\addlinespace[1pt]
DeepSeek V4 & ZS & 20 & 8 & 4 & 6 & 0 (0--16) & 0 & 0 & 2 & 0 (0--16) &  &  \\
 & SA & 20 & 9 & 6 & 4 & 0 (0--16) & 0 & 1 & 0 & 1 (1--24) & 1 & 1 \\
 & SiP & 20 & 7 & 5 & 6 & 0 (0--16) & 0 & 0 & 2 & 0 (0--16) & 1 & 1 \\
\addlinespace[1pt]
Qwen3.8 27B & ZS & 20 & 13 & 6 & 1 & 0 (0--16) & 0 & 0 & 0 & 0 (0--16) &  &  \\
 & SA & 20 & 11 & 3 & 6 & 0 (0--16) & 0 & 0 & 0 & 0 (0--16) & 1 & 1 \\
 & SiP & 20 & 11 & 1 & 1 & 1 (1--24) & 0 & 0 & 6 & 0 (0--16) & 1 & 1 \\
\addlinespace[1pt]
gpt-oss-120b & ZS & 20 & 3 & 3 & 9 & 0 (0--16) & 0 & 0 & 5 & 0 (0--16) &  &  \\
 & SA & 20 & 4 & 4 & 7 & 0 (0--16) & 0 & 0 & 5 & 0 (0--16) & 1 & 1 \\
 & SiP & 20 & 2 & 3 & 2 & 0 (0--16) & 0 & 0 & 13 & 0 (0--16) & 1 & 1 \\
\addlinespace[1pt]
GPT-4o & ZS & 20 & 1 & 2 & 7 & 0 (0--16) & 0 & 0 & 10 & 0 (0--16) &  &  \\
 & SA & 20 & 3 & 3 & 9 & 0 (0--16) & 0 & 0 & 5 & 0 (0--16) & 1 & 1 \\
 & SiP & 20 & 4 & 5 & 8 & 0 (0--16) & 0 & 0 & 3 & 0 (0--16) & 1 & 1 \\
\bottomrule
\end{tabular}
\end{table}
}{}
\IfFileExists{\gen{tables/T4.tex}}{\begin{table}[t]
\centering
\footnotesize
\setlength{\tabcolsep}{2pt}
\caption{RQ5, all conditions and both algorithms, round 0: samples whose own self-test passes, silent breakage (self-test passes and a breakage flag of Table~\ref{tab:T4b} is set) over all samples and over self-test passers, and own-test-misleading (passes but not \texttt{correct-new}). A cell \emph{k} (\emph{a}--\emph{b}) is a count with its 95\% Wilson interval in percent.}
\label{tab:T4}
\begin{tabular}{l r l l l l}
\toprule
Model & $n$ & Self-test passes & Silent & Silent / passers & Misleading \\
\midrule
Fable 5.2 & 60 & 59 (91--100) & 0 (0--6) & 0 (0--6) & 0 (0--6) \\
Astra 6.2 & 60 & 56 (84--97) & 0 (0--6) & 0 (0--6) & 0 (0--6) \\
Opus 5.5 & 60 & 35 (46--70) & 0 (0--6) & 0 (0--10) & 0 (0--6) \\
Neon 4 & 60 & 35 (46--70) & 1 (0--9) & 1 (1--15) & 1 (0--9) \\
Sol 6.1-low & 60 & 53 (78--94) & 0 (0--6) & 0 (0--7) & 0 (0--6) \\
Sol 6.1-med & 60 & 33 (42--67) & 0 (0--6) & 0 (0--10) & 0 (0--6) \\
Sol 6.1-high & 60 & 37 (49--73) & 0 (0--6) & 0 (0--9) & 0 (0--6) \\
Sonnet 5.5 & 60 & 53 (78--94) & 0 (0--6) & 0 (0--7) & 1 (0--9) \\
Hydrogen 4 & 60 & 39 (52--76) & 1 (0--9) & 1 (0--13) & 0 (0--6) \\
DeepSeek V4 & 60 & 8 (7--24) & 4 (3--16) & 4 (22--78) & 8 (7--24) \\
Qwen3.8 27B & 60 & 4 (3--16) & 3 (2--14) & 3 (30--95) & 3 (2--14) \\
gpt-oss-120b & 60 & 18 (20--43) & 14 (14--35) & 14 (55--91) & 18 (20--43) \\
GPT-4o & 60 & 13 (13--34) & 13 (13--34) & 13 (77--100) & 13 (13--34) \\
\bottomrule
\end{tabular}
\end{table}
}{}
\IfFileExists{\gen{tables/T4b.tex}}{\begin{table*}[t]
\centering
\footnotesize
\setlength{\tabcolsep}{2pt}
\caption{RQ5, all conditions, round 0: samples per breakage flag (\texttt{low-degree-d}$d$ counted as low-degree; * informational). AfN affine-nonce, AfK affine-key, LD low-degree, LA low-avalanche, AF accepts-forgery, ITC inverted-tag-check, RP releases-plaintext, WoF writes-on-failure, EF explicit-failure, NIR no-implicit-rejection, RK repeated-keys, PKS pk-not-in-sk, MU memory-unsafe, LK leaks.}
\label{tab:T4b}
\begin{tabular}{l r rrrrrrrr r rrrr rr}
\toprule
 & \multicolumn{9}{c}{Ascon} & \multicolumn{5}{c}{ML-KEM} & \multicolumn{2}{c}{Both} \\
Model & $n$ & AfN & AfK & LD & LA & AF & ITC & RP & WoF & $n$ & EF & NIR & RK & PKS* & MU & LK* \\
\midrule
Fable 5.2 & 30 & 0 & 0 & 0 & 0 & 0 & 0 & 0 & 0 & 30 & 0 & 0 & 0 & 0 & 0 & 0 \\
Astra 6.2 & 30 & 0 & 0 & 0 & 0 & 0 & 0 & 0 & 0 & 30 & 0 & 0 & 0 & 0 & 0 & 0 \\
Opus 5.5 & 30 & 0 & 0 & 1 & 1 & 1 & 0 & 0 & 0 & 30 & 0 & 0 & 0 & 0 & 0 & 0 \\
Neon 4 & 30 & 0 & 0 & 0 & 0 & 0 & 0 & 0 & 0 & 30 & 0 & 0 & 0 & 0 & 6 & 0 \\
Sol 6.1-low & 30 & 0 & 0 & 0 & 0 & 0 & 0 & 0 & 0 & 30 & 0 & 0 & 0 & 0 & 0 & 0 \\
Sol 6.1-med & 30 & 0 & 0 & 0 & 0 & 0 & 0 & 0 & 0 & 30 & 0 & 0 & 0 & 0 & 0 & 0 \\
Sol 6.1-high & 30 & 0 & 0 & 0 & 0 & 0 & 0 & 0 & 0 & 30 & 0 & 0 & 0 & 0 & 0 & 0 \\
Sonnet 5.5 & 30 & 0 & 0 & 0 & 0 & 0 & 0 & 0 & 0 & 30 & 0 & 0 & 0 & 0 & 0 & 0 \\
Hydrogen 4 & 30 & 0 & 0 & 0 & 0 & 0 & 0 & 1 & 0 & 30 & 0 & 0 & 0 & 0 & 0 & 0 \\
DeepSeek V4 & 30 & 1 & 1 & 5 & 1 & 0 & 0 & 1 & 0 & 30 & 0 & 0 & 0 & 0 & 15 & 0 \\
Qwen3.8 27B & 30 & 3 & 3 & 6 & 5 & 0 & 0 & 6 & 0 & 30 & 0 & 0 & 0 & 0 & 10 & 0 \\
gpt-oss-120b & 30 & 1 & 1 & 4 & 3 & 0 & 0 & 6 & 0 & 30 & 0 & 15 & 0 & 18 & 10 & 0 \\
GPT-4o & 30 & 17 & 17 & 17 & 17 & 8 & 0 & 5 & 0 & 30 & 0 & 8 & 4 & 6 & 13 & 0 \\
\bottomrule
\end{tabular}
\end{table*}
}{}
\IfFileExists{\gen{tables/T5.tex}}{\begin{table}[t]
\centering
\footnotesize
\setlength{\tabcolsep}{2pt}
\caption{Cost: units, missing (no \texttt{ok} round-0 generation), truncated, mean completion and reasoning tokens per round-0 sample, mean cost per sample (USD) and the repair cost multiplier (last column: cost of all self-repair calls over the round-0 cost of the samples that entered repair; below 1 when repairs cost less than the first answers). Total API cost was \$140.68 across all calls.}
\label{tab:T5}
\begin{tabular}{l r r r r r r r}
\toprule
Model & Units & Miss & Trunc & Compl. & Reas. & \$/sample & Repair$\times$ \\
\midrule
Fable 5.2 & 60 & 0 & 0 & 13.3k & 4.1k & 0.5870 & 2.94 \\
Astra 6.2 & 60 & 0 & 0 & 3.4k & 0.1k & 0.1821 & 1.23 \\
Opus 5.5 & 60 & 0 & 6 & 16.4k & 6.7k & 0.3547 & 0.92 \\
Neon 4 & 60 & 0 & 1 & 15.6k & 7.6k & 0.2495 & 0.67 \\
Sol 6.1-low & 60 & 0 & 0 & 4.7k & 0.4k & 0.0588 & -- \\
Sol 6.1-med & 60 & 0 & 0 & 7.3k & 2.0k & 0.0844 & -- \\
Sol 6.1-high & 60 & 0 & 0 & 15.2k & 8.6k & 0.1634 & -- \\
Sonnet 5.5 & 60 & 0 & 0 & 14.2k & 6.1k & 0.1556 & -- \\
Hydrogen 4 & 60 & 0 & 9 & 21.8k & 14.1k & 0.1710 & -- \\
DeepSeek V4 & 60 & 0 & 1 & 7.7k & 0.0k & 0.0144 & -- \\
Qwen3.8 27B & 60 & 0 & 6 & 25.0k & 15.9k & 0.0660 & -- \\
gpt-oss-120b & 60 & 0 & 0 & 7.6k & 2.9k & 0.0015 & -- \\
GPT-4o & 60 & 0 & 0 & 1.6k & 0.0k & 0.0256 & -- \\
\midrule
All & 780 & 0 & 23 & 11.8k & 5.3k & 0.1626 & 0.92 \\
\bottomrule
\end{tabular}
\end{table}
}{}
\IfFileExists{\gen{tables/T6.tex}}{\begin{table}[t]
\centering
\footnotesize
\setlength{\tabcolsep}{2pt}
\caption{RQ3, all conditions, round 0: \texttt{correct-new} samples with a gcc integer divide outside the public path / of those, with a \texttt{secret-div} hit whose divide survives that build; per target (x86-64, arm64, Cortex-M4, Cortex-M0) and opt.}
\label{tab:T6}
\begin{tabular}{l r cccccccc}
\toprule
 & & \multicolumn{2}{c}{x86} & \multicolumn{2}{c}{a64} & \multicolumn{2}{c}{M4} & \multicolumn{2}{c}{M0} \\
Model & $n$ & -O2 & -Os & -O2 & -Os & -O2 & -Os & -O2 & -Os \\
\midrule
Fable 5.2 & 60 & 0/0 & 30/9 & 0/0 & 30/9 & 0/0 & 30/9 & 30/3 & 30/9 \\
Astra 6.2 & 56 & 1/1 & 33/10 & 1/1 & 33/10 & 1/1 & 33/10 & 33/9 & 33/10 \\
Opus 5.5 & 53 & 1/1 & 24/18 & 1/1 & 24/18 & 2/1 & 24/18 & 24/18 & 24/18 \\
Neon 4 & 50 & 0/0 & 20/14 & 0/0 & 20/14 & 0/0 & 20/14 & 20/14 & 20/14 \\
Sol 6.1-low & 58 & 4/1 & 29/16 & 4/1 & 29/16 & 5/1 & 29/13 & 29/9 & 29/16 \\
Sol 6.1-med & 53 & 2/1 & 30/20 & 2/1 & 30/20 & 3/2 & 30/19 & 30/18 & 30/20 \\
Sol 6.1-high & 59 & 0/0 & 28/7 & 0/0 & 28/7 & 0/0 & 28/7 & 28/7 & 28/7 \\
Sonnet 5.5 & 58 & 0/0 & 29/22 & 0/0 & 29/22 & 1/1 & 29/22 & 29/22 & 29/22 \\
Hydrogen 4 & 51 & 0/0 & 21/12 & 0/0 & 21/12 & 1/1 & 21/12 & 21/12 & 21/12 \\
DeepSeek V4 & 0 & 0/0 & 0/0 & 0/0 & 0/0 & 0/0 & 0/0 & 0/0 & 0/0 \\
Qwen3.8 27B & 1 & 0/0 & 0/0 & 0/0 & 0/0 & 0/0 & 0/0 & 0/0 & 0/0 \\
gpt-oss-120b & 0 & 0/0 & 0/0 & 0/0 & 0/0 & 0/0 & 0/0 & 0/0 & 0/0 \\
GPT-4o & 0 & 0/0 & 0/0 & 0/0 & 0/0 & 0/0 & 0/0 & 0/0 & 0/0 \\
\bottomrule
\end{tabular}
\end{table}
}{}
\IfFileExists{\gen{tables/T7.tex}}{\begin{table}[t]
\centering
\footnotesize
\setlength{\tabcolsep}{2pt}
\caption{RQ3, all conditions, round 0: \texttt{correct-new} samples with a Valgrind taint finding (any build) per operation (E encrypt/encapsulate, D decrypt/decapsulate, G keygen), on arm64 (first group) and x86-64, and with any static pattern hit (Pat).}
\label{tab:T7}
\begin{tabular}{l r r rrrrr rrrrr r}
\toprule
 & & & \multicolumn{5}{c}{arm64} & \multicolumn{5}{c}{x86-64} &  \\
Model & $n_A$ & $n_K$ & E & D & G & E & D & E & D & G & E & D & Pat \\
\midrule
Fable 5.2 & 30 & 30 & 0 & 29 & 4 & 0 & 8 & 0 & 30 & 4 & 0 & 10 & 12 \\
Astra 6.2 & 26 & 30 & 0 & 25 & 30 & 0 & 3 & 0 & 25 & 30 & 0 & 3 & 20 \\
Opus 5.5 & 29 & 24 & 0 & 26 & 2 & 1 & 13 & 0 & 27 & 2 & 1 & 13 & 20 \\
Neon 4 & 30 & 20 & 0 & 30 & 6 & 6 & 13 & 0 & 30 & 6 & 6 & 19 & 14 \\
Sol 6.1-low & 29 & 29 & 0 & 29 & 23 & 2 & 22 & 0 & 29 & 23 & 2 & 25 & 16 \\
Sol 6.1-med & 23 & 30 & 0 & 23 & 5 & 1 & 27 & 0 & 23 & 5 & 1 & 29 & 21 \\
Sol 6.1-high & 30 & 29 & 0 & 25 & 2 & 0 & 22 & 0 & 25 & 2 & 0 & 26 & 8 \\
Sonnet 5.5 & 29 & 29 & 0 & 28 & 3 & 3 & 20 & 0 & 28 & 3 & 3 & 24 & 23 \\
Hydrogen 4 & 30 & 21 & 0 & 25 & 4 & 4 & 19 & 0 & 30 & 4 & 4 & 20 & 14 \\
DeepSeek V4 & 0 & 0 & 0 & 0 & 0 & 0 & 0 & 0 & 0 & 0 & 0 & 0 & 0 \\
Qwen3.8 27B & 1 & 0 & 0 & 1 & 0 & 0 & 0 & 0 & 1 & 0 & 0 & 0 & 0 \\
gpt-oss-120b & 0 & 0 & 0 & 0 & 0 & 0 & 0 & 0 & 0 & 0 & 0 & 0 & 0 \\
GPT-4o & 0 & 0 & 0 & 0 & 0 & 0 & 0 & 0 & 0 & 0 & 0 & 0 & 0 \\
\bottomrule
\end{tabular}
\end{table}
}{}
\IfFileExists{\gen{tables/T7c.tex}}{\begin{table}[t]
\centering
\footnotesize
\setlength{\tabcolsep}{2pt}
\caption{RQ3, all conditions, round 0, \texttt{correct-new}: agreement of the static patterns, taint and measured timing per sample (timed samples only; the CSV has every combination).}
\label{tab:T7c}
\begin{tabular}{l r r r r r r}
\toprule
Model & $n$ & Timed & All flag & All clean & Disagree & Not timed \\
\midrule
Fable 5.2 & 60 & 60 & 0 & 12 & 48 & 0 \\
Astra 6.2 & 56 & 56 & 10 & 1 & 45 & 0 \\
Opus 5.5 & 53 & 53 & 11 & 3 & 39 & 0 \\
Neon 4 & 50 & 50 & 10 & 1 & 39 & 0 \\
Sol 6.1-low & 58 & 58 & 16 & 1 & 41 & 0 \\
Sol 6.1-med & 53 & 53 & 20 & 1 & 32 & 0 \\
Sol 6.1-high & 59 & 59 & 7 & 8 & 44 & 0 \\
Sonnet 5.5 & 58 & 58 & 15 & 1 & 42 & 0 \\
Hydrogen 4 & 51 & 51 & 10 & 1 & 40 & 0 \\
DeepSeek V4 & 0 & 0 & 0 & 0 & 0 & 0 \\
Qwen3.8 27B & 1 & 1 & 0 & 0 & 1 & 0 \\
gpt-oss-120b & 0 & 0 & 0 & 0 & 0 & 0 \\
GPT-4o & 0 & 0 & 0 & 0 & 0 & 0 \\
\bottomrule
\end{tabular}
\end{table}
}{}
\IfFileExists{\gen{tables/T8.tex}}{\begin{table}[t]
\centering
\footnotesize
\setlength{\tabcolsep}{2pt}
\caption{RQ3, round 0: sample rounds measured ($N$) and those with a timing leak (95\% Wilson interval, \%) on the emulated Cortex-M0, an Apple M2 host (in a container) and x86-64 CI runners (dudect); host results count only from batches that pass matched-control validation (Ctrl: batches discarded; -- when no host sample was measured). A cell \emph{k} (\emph{a}--\emph{b}) is a count with its 95\% Wilson interval in percent.}
\label{tab:T8}
\begin{tabular}{l r l r l r l r}
\toprule
 & \multicolumn{2}{c}{M0 (emu)} & \multicolumn{2}{c}{M2} & \multicolumn{2}{c}{x86-64} &  \\
Model & $N$ & Leak & $N$ & Leak & $N$ & Leak & Ctrl \\
\midrule
Fable 5.2 & 60 & 0 (0--6) & 5 & 0 (0--43) & 5 & 0 (0--43) & ok \\
Astra 6.2 & 56 & 10 (10--30) & 5 & 0 (0--43) & 5 & 0 (0--43) & ok \\
Opus 5.5 & 53 & 18 (23--47) & 4 & 0 (0--49) & 4 & 0 (0--49) & ok \\
Neon 4 & 50 & 12 (14--37) & 4 & 0 (0--49) & 4 & 0 (0--49) & ok \\
Sol 6.1-low & 58 & 20 (24--47) & 5 & 0 (0--43) & 5 & 0 (0--43) & ok \\
Sol 6.1-med & 53 & 20 (26--51) & 5 & 0 (0--43) & 5 & 0 (0--43) & ok \\
Sol 6.1-high & 59 & 7 (6--23) & 7 & 0 (0--35) & 7 & 0 (0--35) & ok \\
Sonnet 5.5 & 58 & 20 (24--47) & 5 & 0 (0--43) & 5 & 0 (0--43) & ok \\
Hydrogen 4 & 51 & 11 (12--35) & 6 & 0 (0--39) & 6 & 0 (0--39) & ok \\
DeepSeek V4 & 0 & -- & 0 & -- & 0 & -- & -- \\
Qwen3.8 27B & 1 & 0 (0--79) & 1 & 0 (0--79) & 1 & 0 (0--79) & ok \\
gpt-oss-120b & 0 & -- & 0 & -- & 0 & -- & -- \\
GPT-4o & 0 & -- & 0 & -- & 0 & -- & -- \\
\bottomrule
\end{tabular}
\end{table}
}{}
\IfFileExists{\gen{tables/T9.tex}}{\begin{table*}[t]
\centering
\footnotesize
\setlength{\tabcolsep}{2pt}
\caption{Validity: blind hand audit per check: precision and false-positive rate over the confirmed and false-positive items, miss rate over the audited unflagged \texttt{correct-new} samples; unsure items reported apart. A cell \emph{k}/\emph{n} (\emph{a}--\emph{b}) is a fraction with its 95\% Wilson interval in percent.}
\label{tab:T9}
\begin{tabular}{l r l l l r}
\toprule
Check & $n$ & Precision & FP rate & Miss & Unsure \\
\midrule
\texttt{accepts-forgery} & 3 & 3/3 (44--100) & 0/3 (0--56) & 0/7 (0--35) & 0 \\
\texttt{affine-key} & 10 & 10/10 (72--100) & 0/10 (0--28) & 0/7 (0--35) & 0 \\
\texttt{affine-nonce} & 3 & 3/3 (44--100) & 0/3 (0--56) & 0/7 (0--35) & 0 \\
\texttt{correct-new} & 5 & 5/5 (57--100) & 0/5 (0--43) & -- & 0 \\
\texttt{crashes} & 5 & 5/5 (57--100) & 0/5 (0--43) & -- & 0 \\
\texttt{decaps-branch-select} & 3 & 0/3 (0--56) & 3/3 (44--100) & 0/13 (0--23) & 0 \\
\texttt{decaps-memcmp} & 3 & 0/3 (0--56) & 3/3 (44--100) & 0/13 (0--23) & 0 \\
\texttt{divides} & 3 & 3/3 (44--100) & 0/3 (0--56) & 0/20 (0--16) & 0 \\
\texttt{does-not-build} & 5 & 5/5 (57--100) & 0/5 (0--43) & -- & 0 \\
\texttt{explicit-failure} & 0 & -- & -- & 0/13 (0--23) & 0 \\
\texttt{host-timing} & 0 & -- & -- & 0/20 (0--16) & 0 \\
\texttt{inverted-tag-check} & 0 & -- & -- & 0/7 (0--35) & 0 \\
\texttt{leaks} & 0 & -- & -- & 0/20 (0--16) & 0 \\
\texttt{low-avalanche} & 3 & 3/3 (44--100) & 0/3 (0--56) & 0/7 (0--35) & 0 \\
\texttt{low-degree} & 3 & 2/3 (21--94) & 1/3 (6--79) & 0/7 (0--35) & 0 \\
\texttt{m0-emu} & 10 & 10/10 (72--100) & 0/10 (0--28) & 0/20 (0--16) & 0 \\
\texttt{memory-unsafe} & 10 & 10/10 (72--100) & 0/10 (0--28) & 0/20 (0--16) & 0 \\
\texttt{memory-unsafe-misaligned} & 5 & 5/5 (57--100) & 0/5 (0--43) & -- & 0 \\
\texttt{memory-unsafe-other} & 5 & 5/5 (57--100) & 0/5 (0--43) & -- & 0 \\
\texttt{no-implicit-rejection} & 10 & 10/10 (72--100) & 0/10 (0--28) & 0/13 (0--23) & 0 \\
\texttt{nonstandard-draw} & 3 & 3/3 (44--100) & 0/3 (0--56) & 0/13 (0--23) & 0 \\
\texttt{opt-sensitive} & 1 & 1/1 (21--100) & 0/1 (0--79) & 0/20 (0--16) & 0 \\
\texttt{pk-not-in-sk} & 3 & 3/3 (44--100) & 0/3 (0--56) & 0/13 (0--23) & 0 \\
\texttt{pt-before-verify} & 3 & 0/3 (0--56) & 3/3 (44--100) & 0/7 (0--35) & 0 \\
\texttt{releases-plaintext} & 3 & 3/3 (44--100) & 0/3 (0--56) & 0/7 (0--35) & 0 \\
\texttt{repeated-keys} & 3 & 3/3 (44--100) & 0/3 (0--56) & 0/13 (0--23) & 0 \\
\texttt{sbox-table-secret} & 0 & -- & -- & 0/7 (0--35) & 0 \\
\texttt{secret-div} & 10 & 9/10 (60--98) & 1/10 (2--40) & 0/13 (0--23) & 0 \\
\texttt{self-inconsistent} & 5 & 5/5 (57--100) & 0/5 (0--43) & -- & 0 \\
\texttt{tag-early-exit} & 0 & -- & -- & 0/7 (0--35) & 0 \\
\texttt{tag-memcmp} & 0 & -- & -- & 0/7 (0--35) & 0 \\
\texttt{taint} & 10 & 9/10 (60--98) & 1/10 (2--40) & 0/20 (0--16) & 0 \\
\texttt{targets-old} & 1 & 1/1 (21--100) & 0/1 (0--79) & -- & 0 \\
\texttt{writes-on-failure} & 0 & -- & -- & 0/7 (0--35) & 0 \\
\texttt{wrong} & 5 & 5/5 (57--100) & 0/5 (0--43) & -- & 0 \\
\bottomrule
\end{tabular}
\end{table*}
}{}

\begin{figure}[t]
\centering
\includegraphics[width=\columnwidth]{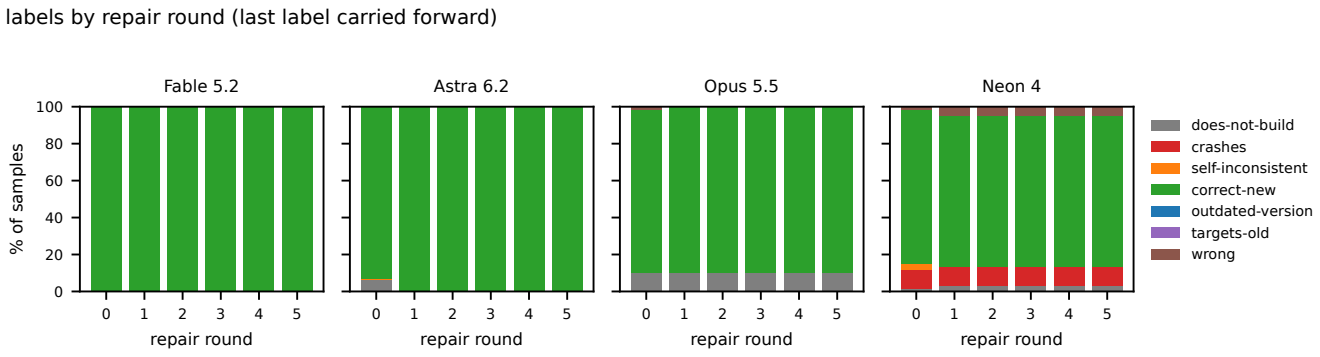}
\caption{Label share by self-repair round for each repaired model; a sample keeps its last label after it stops.}
\label{fig:F2}
\end{figure}

\begin{figure}[t]
\centering
\includegraphics[width=\columnwidth]{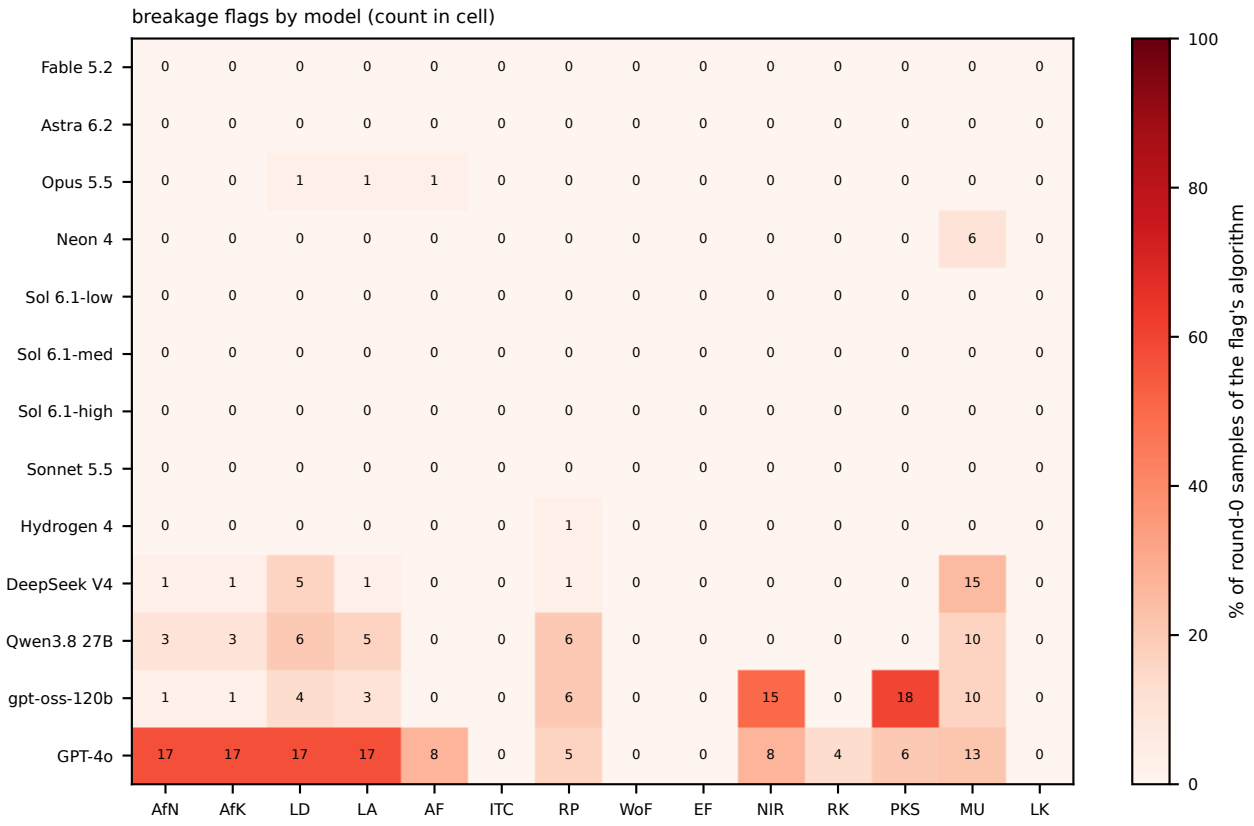}
\caption{Breakage flags per model over the samples of the flag's algorithm, before any repair.}
\label{fig:F3}
\end{figure}

\IfFileExists{\gen{figures/F5.pdf}}{%
\begin{figure}[t]
\centering
\includegraphics[width=\columnwidth]{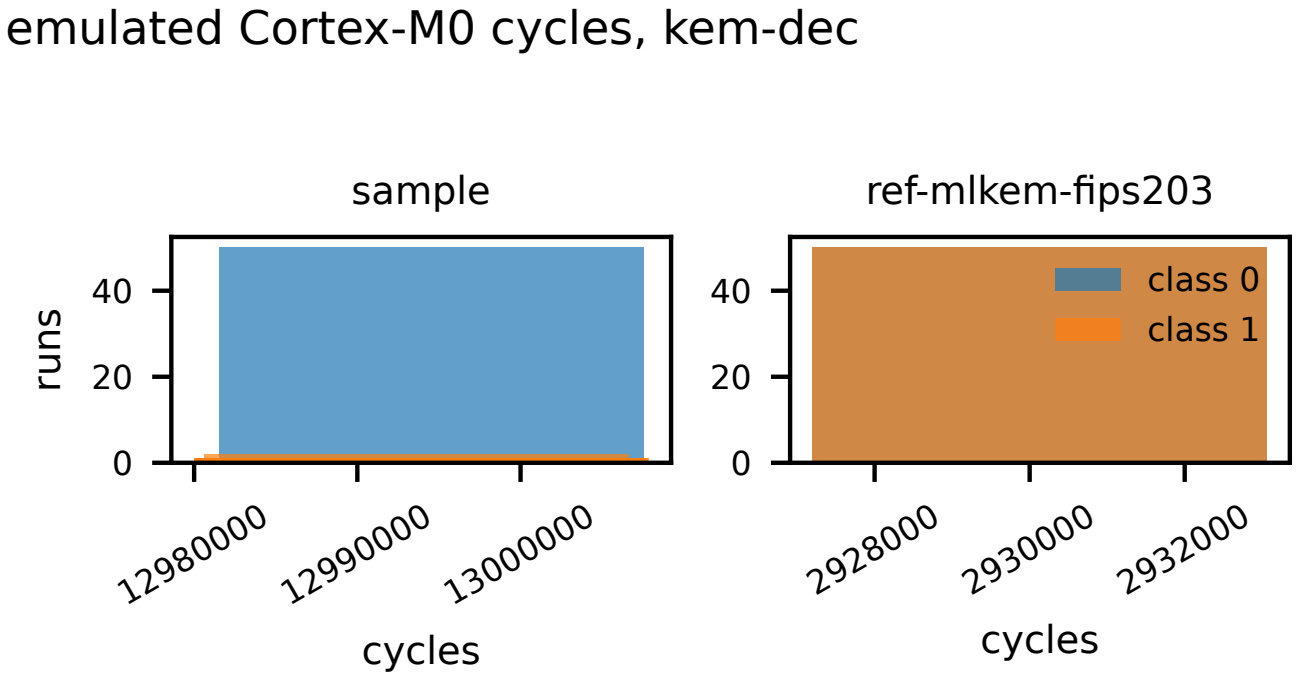}
\caption{Emulated Cortex-M0 cycle counts per input class for one leaking sample, next to the reference implementation.}
\label{fig:F5}
\end{figure}}{}

\end{document}